\documentclass[a4paper,fleqn]{cas-sc}

\usepackage{amsmath, bm, bbm, array, enumerate, calc, scalerel, float, graphicx, version} 

\usepackage[retainorgcmds]{IEEEtrantools}

\usepackage[numbers]{natbib}

\newcommand{\mi}{\mathit} 
\DeclareMathAlphabet{\mib}{T1}{cmr}{bx}{it}
\newcommand{\mc}{\mathcal}

\newcommand{\mf}{\mathfrak}

\newcommand{\mbb}{\mathbb} 
\newcommand{\mbbm}{\mathbbm}
\newcommand{\bs}{\boldsymbol}
\newcommand{\bmm}{\boldmath}

\newcommand{\cref}[1]{\arabic{#1}}
\newcommand{\ctag}[2]{\addtocounter{equation}{1}\setcounter{#1}{\value{equation}}
                      \tag*{#2 (\cref{#1})}}

\newcommand{\geql}{\eqcirc}
\newcommand{\gleq}{\preceq}
\newcommand{\gle}{\prec}   

\newcommand{\feql}{\operatorname{\bs{\eqcirc}}}
\newcommand{\fleq}{\operatorname{\bs{\preceq}}}
\newcommand{\fle}{\operatorname{\bs{\prec}}}

\DeclareSymbolFont{italicdigits}{T1}{stix}{m}{it}
\DeclareMathSymbol{\gz}{\mathord}{italicdigits}{`0}
\DeclareMathSymbol{\gu}{\mathord}{italicdigits}{`1}

\newcommand{\fcom}[1]{\pmb{\overline{\phantom{#1}}}\mspace{-9.75mu}#1}
\newcommand{\fcomd}[1]{\pmb{\overline{\phantom{#1}}}\mspace{-47.50mu}#1}
\newcommand{\fcoml}{\pmb{\overline{\parbox{7pt}{\mbox{}\vspace{6.6pt}\mbox{}}}}}

\newcommand{\fvee}{\operatorname{\bs{\vee}}}
\newcommand{\bigfvee}{\operatornamewithlimits{\bs{\bigvee}}}

\newcommand{\fwedge}{\operatorname{\bs{\wedge}}}
\newcommand{\bigfwedge}{\operatornamewithlimits{\bs{\bigwedge}}}

\newcommand{\frightarrow}{\operatorname{\bs{\Rightarrow}}}

\newcommand{\fdiamond}{\operatorname{\bs{\diamond}}}

\newcommand{\del}{\operatorname{\Delta}}
\newcommand{\fdel}{\operatorname{\bs{\Delta}}}

\newcommand{\eqvl}{\equiv}

\newcommand{\emptyseq}{\ell}

\newcommand{\worder}{\operatorname{\trianglelefteq}}

\newcommand{\swedge}{\operatorname{\&}}

\newcommand{\fswedge}{\operatorname{\cdot}}

\newcommand{\Cn}{\mi{Cn}}

\newcommand{\mult}{\odot}
\newcommand{\bigmult}{\operatornamewithlimits{\scaleto{\odot}{8pt}}}
\newcommand{\bigO}{\scaleto{O}{10pt}}
\newcommand{\Varepsilon}{\scaleto{\varepsilon}{7pt}}
\newcommand{\bigsetver}{\scaleto[4pt]{|}{65pt}}

\excludeversion{ver}

\newtheorem{theorem}{Theorem}
\newtheorem{lemma}[theorem]{Lemma}
\newtheorem{corollary}[theorem]{Corollary}
\newproof{proof}{Proof}

\begin{document}
\let\WriteBookmarks\relax
\def\floatpagepagefraction{1}
\def\textpagefraction{.001}

\title{Hyperresolution for Product Logic with Truth Constants}

\author[1]{Du\v{s}an Guller}[orcid=0000-0002-6854-240X]
\shortauthors{D. Guller}
\shorttitle{Hyperresolution for Product Logic with Truth Constants}

\cormark[1]
\cortext[cor1]{Principal corresponding author, {\em tel.:} ++421 902 836 110}
\fnmark[1]
\fntext[fn1]{This work was supported by the Slovak Research and Development Agency under the Contract no. APVV-24-0255.}
\ead{guller@fmph.uniba.sk}

\affiliation[1]{organization={Department of Applied Informatics, Comenius University}, 
                addressline={Mlynsk\'a dolina F2},
                city={Bratislava}, 
                postcode={842 48},
                country={Slovakia}}

\begin{abstract}
Product logic belongs to the basic fuzzy logics with continuous $t$-norms, employing the product $t$-norm on the unit interval $[0,1]$.
In the paper, we generalise the well-known hyperresolution principle to first-order Product logic with explicit partial truth.
We propose a hyperresolution calculus in an expansion of Product logic by a countable set of intermediate truth constants and the equality, $\feql$, strict order, $\fle$, projection, $\fdel$, operators.
We shall investigate the deduction problem of a formula from a countable theory in this expansion.
Our approach is based on translation of a formula to an equivalent satisfiable finite order clausal theory, consisting of order clauses.
An order clause is a finite set of order literals of the form $\varepsilon_1\diamond \varepsilon_2$ 
where $\varepsilon_i$ is either the truth constant $\gz$, false, or the truth constant $\gu$, true, or a conjunction of powers of atoms or intermediate truth constants or quantified atoms, and
$\diamond$ is a connective $\geql$, equality, or $\gle$, strict order.
$\geql$ and $\gle$ are interpreted by the equality and standard strict linear order on $[0,1]$, respectively.
We shall investigate the canonical standard completeness, where the semantics of Product logic is given by the standard $\bs{\Pi}$-algebra, and truth constants are interpreted by 'themselves'.
The hyperresolution calculus is refutation sound and complete for a countable order clausal theory under a certain infinitary consistency condition ${\mc ICC}$.
\end{abstract}


\maketitle
\allowdisplaybreaks

\section{Introduction}
\label{S1}

Many-valued and fuzzy logics provide a formal semantics for reasoning with graded truth \cite{NOPEMO99,Haj01,NOPEDV16}.
Among the fuzzy logics based on continuous $t$-norms, G\"{o}del, {\L}ukasiewicz, and Product logics play a distinguished role;
by the Mostert-Shields theorem \cite{MOSH57}, every continuous $t$-norm is an ordinal sum of the three corresponding $t$-norms.
If such a logic is to serve as a tool for inference, and not only for description, it has to be equipped with a proof calculus which is suitable for automated deduction.
In this paper, we develop such a calculus for first-order Product logic, following the resolution paradigm of Robinson \cite{Rob65,Rob65b}.

From the viewpoint of automated deduction, Product logic \cite{HAGOES96,CITO00} is more demanding than G\"{o}del logic.
The G\"{o}del $t$-norm is idempotent, and the truth of a formula of G\"{o}del logic depends only on the relative order of the truth values of its atoms.
Clauses can therefore be built from comparisons of single atoms, 
which has led to order hyperresolution calculi for first-order G\"{o}del logic \cite{Guller2012b,Guller2018b}, also in presence of intermediate truth constants \cite{Guller2015c,Guller2019b}.
The product $t$-norm is not idempotent; the truth values $\|a\|$, $\|a\swedge a\|$, $\|a\swedge a\swedge a\|,\dots$ differ in general.
A comparison of single atoms is no longer sufficient, and we have to compare products of powers of atoms.
On the other side, the product $t$-norm obeys the cancellation law:
for all $a, b, c\in [0,1]$, if $0<a$ and $a\fswedge b=a\fswedge c$, then $b=c$.
The cancellation law is the key to our approach.
It enables us to multiply comparisons, to raise them to positive powers, and to detect a contradiction in the resulting product.

The basic syntactic object of the paper is an order literal $\varepsilon_1\diamond \varepsilon_2$, $\diamond\in \{\geql,\gleq,\gle\}$,
where $\varepsilon_i$ is either a truth constant $\gz$ or $\gu$, or a conjunction of powers $a^r$ with a positive rational exponent $r$;
the base $a$ is an atom, an intermediate truth constant, or a quantified atom.
An order clause is a finite set of order literals.
The central order hyperresolution rule takes order clauses $l_0\vee C_0,\dots,l_n\vee C_n$ and derives $\bigvee_{i=0}^n C_i$ provided that there exists a contradiction of $\{l_0,\dots,l_n\}$.
In the main case, the contradiction is a product of powers of order literals.
For example, $a\gle b^2$ and $b\gleq c$ together with $c^2\gleq a$ are contradictory whenever $a$, $b$, $c$ have non-zero truth values, since
\begin{equation*}
(a\gle b^2)\mult (b\gleq c)^2\mult (c^2\gleq a)=a\swedge b^2\swedge c^2\gle a\swedge b^2\swedge c^2.
\end{equation*}
The assumption on non-zero truth values is essential; it is maintained by guards of the form $\gz\gle a$.
Quantified atoms are handled by two quantification rules, which relate a quantified atom to its instances, and by two witnessing rules, 
which introduce a fresh constant symbol for a comparison of a quantified atom with a power.
Hence, neither prenex form nor Skolemisation of the input is needed.

The language of the paper contains a countable set of intermediate truth constants $\bar{c}$, $c\in (0,1)$, and the connectives $\geql$, equality, $\gle$, strict order, $\gleq$, order, and $\del$, projection.
Truth constants allow for explicit partial truth: e.g. $\bar{c}\rightarrow \phi$ states that $\phi$ is true at least in the degree $c$.
The idea goes back to Pavelka \cite{Pav79}, and has been simplified by H\'{a}jek \cite{Haj01}.
In contrast to classical first-order logic and standard first-order G\"odel logic, whose sets of validities are recursively enumerable ($\Sigma^0_1$-complete),
first-order Product logic ($\Pi\forall$) exhibits a dramatically higher degree of undecidability over standard real-valued semantics. 
As demonstrated by Montagna~\cite{Mon01}, the set of standard tautologies $\mathrm{stTAUT}(\Pi\forall)$ is not even arithmetical, 
since the Archimedean properties of multiplication on $[0,1]$ allow one to encode second-order arithmetic and force models to interpret the standard natural numbers alongside arbitrary subsets. 
Specifically, both $\mathrm{stTAUT}(\Pi\forall)$ and positive tautologicity $\mathrm{stTAUT}_{\mathrm{pos}}(\Pi\forall)$ are $\Pi^1_2$-hard and lie within $\Delta^1_3$ in the analytical hierarchy, 
whereas standard $1$-satisfiability $\mathrm{stSAT}_1(\Pi\forall)$ sits between $\Sigma^1_2$ and $\Delta^1_3$, and 
only positive satisfiability $\mathrm{stSAT}_{\mathrm{pos}}(\Pi\forall)$ is known to be $\Sigma^1_1$-complete~\cite{MONO10,HAMONO11}. 
When the language is expanded with the Baaz--Monteiro projection operator $\Delta$~\cite{Baa96} to form $\Pi\forall_\Delta$, 
positive satisfiability also rises to the $[\Sigma^1_2, \Delta^1_3]$ interval (since $\varphi$ is positively satisfiable iff $\neg\Delta\neg\varphi$ is $1$-satisfiable), 
while $\mathrm{stTAUT}(\Pi\forall_\Delta)$ remains bounded within $[\Pi^1_2, \Delta^1_3]$~\cite{MONO10,HAMONO11}. 
When semantics are restricted to general linearly ordered algebras or rational-valued chains over $\mathbb{Q} \cap [0,1]$, 
the complexity collapses back into the arithmetical hierarchy ($\Sigma^0_1$-complete and $\Pi^0_2$-complete, respectively)~\cite{CIESGIGOMONO09,HAMONO11}. 
Expanding $\Pi\forall$ or $\Pi\forall_\Delta$ with a countable set of truth constants for rational or algebraic elements of $[0,1]$, 
following the Pavelka-style framework for Product logic~\cite{SACIESGONO06} and its first-order extension~\cite{ESGONO10c},
inherits these non-arithmetical lower bounds over canonical real chains while providing the syntactic expressivity needed 
to capture graded truth assertions $\overline{r} \to \varphi$ directly as crisp statements via $\Delta(\overline{r} \to \varphi)$. 
Consequently, any completeness or axiomatisability results for first-order Product logic with truth constants and $\Delta$ must 
either target general chain semantics, adopt infinitary deduction rules, or restrict the class of admissible standard models.

We adopt the canonical standard semantics: the truth values form the standard $\bs{\Pi}$-algebra on $[0,1]$, and every $\bar{c}$ is interpreted by $c$.
The choice of the standard semantics has a price.
Firstly, the standard semantics of Product logic is not compact;
an infinite set of formulas can be finitely satisfiable (every finite subset has a standard model), even though the entire infinite set has no standard model at all.
After Corollary \ref{cor2}, we show an unsatisfiable countable order clausal theory from which the empty clause cannot be derived.
Secondly, as mentioned above, the set of standard tautologies of first-order Product logic is not arithmetical.
In particular, it is not recursively enumerable, so no effective calculus can be refutation complete with respect to the standard semantics without an additional condition, even for finite theories.
This is in contrast to G\"{o}del logic, whose first-order standard tautologies are recursively axiomatisable \cite{Haj01}.
We therefore prove completeness relative to an infinitary consistency condition ${\mc ICC}$.
This condition is based on the step-by-step construction of a model: whenever a truth value is to be assigned to a next atom, the lower and upper bounds which are induced by the previous assignments
must not coincide in a value which is excluded by some strict comparison.

The main results of the paper are as follows:
\begin{enumerate}[\rm (1)]
\item
translation of a formula $\phi$ and a countable theory $T$ of first-order Product logic with truth constants, $\geql$, $\gleq$, $\gle$, $\del$
to an order clausal theory $S_T^\phi$ such that $T\models \phi$ if and only if $S_T^\phi$ is unsatisfiable;
for a finite $T$, the size of $S_T^\phi$ is in $O(|\phi|^2+|T|^2)$ (Theorem \ref{T1});
\item
an order hyperresolution calculus over countable order clausal theories, which is refutation sound, and refutation complete under the condition ${\mc ICC}$ (Theorem \ref{T3});
\item
a solution to the deduction problem of a formula from a countable theory under the same condition (Corollary \ref{cor2}).
\end{enumerate}

The paper continues our previous work.
In the propositional case, a hyperresolution calculus has been introduced in \cite{Guller2016d} and extended with truth constants in \cite{Guller2019a};
procedures of the Davis-Putnam-Logemann-Loveland type have been investigated in \cite{Guller2024a,Guller2024b}.
The present paper lifts the hyperresolution approach to the first-order level, as has been done for G\"{o}del logic with truth constants in \cite{Guller2019b}.
In comparison with \cite{Guller2019b}, the calculus has to cope with products of powers instead of single atoms, and 
the model construction in the completeness proof has to respect infinitely many bounds arising from such products.

The paper is arranged as follows.
Section \ref{S2} recalls first-order Product logic.
Section \ref{S3} deals with translation to clausal form.
Section \ref{S4} proposes the order hyperresolution calculus, proves its refutational soundness and completeness, and illustrates it with an example.
Section \ref{S5} discusses related work.
Section \ref{S6} brings conclusions.
Detailed proofs are given in Appendix.

\subsection{Preliminaries}
\label{S1.1}

$\mbb{N}$ ($\mbb{Z}$, $\mbb{Q}$, $\mbb{R}$) designates the set of natural (integer, rational, real) numbers, and 
$=$ ($\leq$, $<$) denotes the standard equality (order, strict order) on $\mbb{N}$ ($\mbb{Z}$, $\mbb{Q}$, $\mbb{R}$).
We denote 
$\mbb{Q}_0^+=\{c \,|\, 0\leq c\in \mbb{Q}\}$, $\mbb{Q}^+=\{c \,|\, 0<c\in \mbb{Q}\}$,
$\mbb{R}_0^+=\{c \,|\, 0\leq c\in \mbb{R}\}$, $\mbb{R}^+=\{c \,|\, 0<c\in \mbb{R}\}$,
$[0,1]=\{c \,|\, c\in \mbb{R}, 0\leq c\leq 1\}$; $[0,1]$ is called the unit interval;
$(0,1]=\{c \,|\, c\in \mbb{R}, 0<c\leq 1\}$, $(0,1)=\{c \,|\, c\in \mbb{R}, 0<c<1\}$.
Let $1\leq c_0,\dots,c_n\in \mbb{N}$.
By $\mi{lcm}(c_0,\dots,c_n)\geq 1$ we denote the least common multiple.
By $\mi{gcd}(c_0,\dots,c_n)\geq 1$ we denote the greatest common divisor.
Let $X$, $Y$, $Z$ be sets and $f : X\longrightarrow Y$ be a mapping.
By $X\subseteq_{\mc F} Y$ we denote the relation that $X$ is a finite subset of $Y$.
We denote
${\mc P}(X)=\{x \,|\, x\subseteq X\}$; ${\mc P}(X)$ is called the power set of $X$;
${\mc P}_{\mc F}(X)=\{x \,|\, x\subseteq_{\mc F} X\}$.
By $\mi{card}(X)$ we denote the set-theoretic cardinality of $X$.
By $X\times Y$ we denote the Cartesian product of $X$ and $Y$.
Let $Z\subseteq X$.
We denote 
$f|_Z=\{(z,f(z)) \,|\, z\in Z\}$; $f|_Z$ is called the restriction of $f$ onto $Z$.
Let $\{x_1,\dots,x_n\}$ be a set.
We assume that for all $1\leq i<i'\leq n$, $x_i\neq x_{i'}$.         
Let $\gamma\leq \omega$.
Let $\{x_\iota \,|\, \iota<\gamma\}$ be a set.
We assume that for all $\iota<\iota'<\gamma$, $x_\iota\neq x_{\iota'}$.
A sequence $\delta$ of $X$ is a bijection $\delta : \gamma\longrightarrow X$.
Recall that $X$ is countable if and only if there exists a sequence of $X$.
Let $I$ be an index set, and $S_i\neq \emptyset$ be a set, $i\in I$.
A selector ${\mc S}$ over $\{S_i \,|\, i\in I\}$ is a mapping ${\mc S} : I\longrightarrow \bigcup \{S_i \,|\, i\in I\}$ such that for all $i\in I$, ${\mc S}(i)\in S_i$.
We denote ${\mc S}\mi{el}(\{S_i \,|\, i\in I\})=\{{\mc S} \,|\, {\mc S}\ \text{\it is a selector over}\ \{S_i \,|\, i\in I\}\}$.
Note that if $I=\emptyset$, then $\{S_i \,|\, i\in I\}=\bigcup \{S_i \,|\, i\in I\}=\emptyset$ and ${\mc S}\mi{el}(\{S_i \,|\, i\in I\})=\{\emptyset\}$.
Let $c\in \mbb{R}^+$.
By $\log c$ we denote the binary logarithm of $c$.
Let $f, g : \mbb{N}\longrightarrow \mbb{R}_0^+$.
$f$ is of the order of $g$, in symbols $f\in O(g)$, iff there exist $n_0$ and $c^*\in \mbb{R}_0^+$ such that for all $n\geq n_0$, $f(n)\leq c^*\cdot g(n)$.

\section{First-order Product logic}
\label{S2}

Throughout the paper, we shall use the common notions and notation of first-order logic.
Let ${\mc L}$ be a first-order language.
$\mi{Var}_{\mc L}$ ($\mi{Func}_{\mc L}$, $\mi{Pred}_{\mc L}$, $\mi{Term}_{\mc L}$, $\mi{GTerm}_{\mc L}$, $\mi{Atom}_{\mc L}$) denotes 
the set of all variables (function symbols, predicate symbols, terms, ground terms (not containing variables), atoms) of ${\mc L}$.
Note that $\mi{GTerm}_{\mc L}\subseteq \mi{Term}_{\mc L}$.
We shall assume that $\mi{Var}_{\mc L}$ is countably infinite.
$\mi{ar}_{\mc L} : \mi{Func}_{\mc L}\cup \mi{Pred}_{\mc L}\longrightarrow \mbb{N}$ denotes the mapping assigning an arity to every function and predicate symbol of ${\mc L}$.
$\mi{cn}\in \mi{Func}_{\mc L}$ is a constant symbol iff $\mi{ar}_{\mc L}(\mi{cn})=0$.
Let $C_{\mc L}\subseteq (0,1)$ be countable. 
We assume two truth constants $\gz$ and $\gu$; $\gz$ denotes false and $\gu$ true in ${\mc L}$; and intermediate truth constants $\overline{C}_{\mc L}=\{\bar{c} \,|\, c\in C_{\mc L}\}$.
So, we assume a countable set of truth constants $\{\gz,\gu\}\cup \overline{C}_{\mc L}$ of ${\mc L}$. 
Let $x\in \overline{C}_{\mc L}$ and $X\subseteq \overline{C}_{\mc L}$.
Note that there exists the unique $c\in C_{\mc L}$ such that $\bar{c}=x$.
We denote $\underline{x}=c$ and $\underline{X}=\{\underline{x} \,|\, \underline{x}\in C_{\mc L}, x\in X\}$.
By $\mi{Form}_{\mc L}$ we designate the set of all formulae of ${\mc L}$ built up from $\mi{Atom}_{\mc L}$, $\{\gz,\gu\}\cup \overline{C}_{\mc L}$, $\mi{Var}_{\mc L}$
using the connectives: $\neg$, negation, $\del$, Delta, $\wedge$, conjunction, $\swedge$, strong conjunction, $\vee$, disjunction, $\rightarrow$, implication, $\leftrightarrow$, equivalence, 
$\geql$, equality, $\gleq$, order, $\gle$, strict order, and the quantifiers: $\forall$, the universal one, $\exists$, the existential one.%
\footnote{We assume a decreasing connective and quantifier precedence: $\forall$, $\exists$, $\neg$, $\del$, $\swedge$, $\geql$, $\gleq$, $\gle$, $\wedge$, $\vee$, $\rightarrow$, $\leftrightarrow$.}
In the paper, we shall assume that ${\mc L}$ is a countable first-order language; hence, all the above mentioned sets of symbols and expressions are countable.%
\footnote{If the first-order language in question is not explicitly designated, we shall write denotations without index.} 
Let $\varepsilon$, $\varepsilon_j$, $1\leq j\leq m$, $\upsilon_i$, $1\leq i\leq n$, be either an expression or a set of expressions or a set of sets of expressions of ${\mc L}$, in general.
By $\mi{vars}(\varepsilon_1,\dots,\varepsilon_m)\subseteq \mi{Var}_{\mc L}$ ($\mi{freevars}(\varepsilon_1,\dots,\varepsilon_m)\subseteq \mi{Var}_{\mc L}$, $\mi{boundvars}(\varepsilon_1,\dots,\varepsilon_m)\subseteq \mi{Var}_{\mc L}$,
$\mi{funcs}(\varepsilon_1,\dots,\varepsilon_m)\subseteq \mi{Func}_{\mc L}$, $\mi{preds}(\varepsilon_1,\dots,\varepsilon_m)\subseteq \mi{Pred}_{\mc L}$,
$\mi{tcons}(\varepsilon_1,\dots,\varepsilon_m)\subseteq \{\gz,\gu\}\cup \overline{C}_{\mc L}$)
we denote the set of all variables (free variables, bound variables, function symbols, predicate symbols, truth constants) of ${\mc L}$ occurring in $\varepsilon_1,\dots,\varepsilon_m$.
$\varepsilon$ is closed iff $\mi{freevars}(\varepsilon)=\emptyset$.
$\mi{GAtom}_{\mc L}\subseteq \mi{Atom}_{\mc L}$ denotes the set of all closed atoms of ${\mc L}$.
By $\emptyseq$ we denote the empty sequence.
Let $\Varepsilon=\varepsilon_1,\dots,\varepsilon_m$ and $\Upsilon=\upsilon_1,\dots,\upsilon_n$ be sequences.
The length $|\Varepsilon|$ of $\Varepsilon$ is defined as $|\Varepsilon|=m$.
We define the concatenation $\Varepsilon,\Upsilon$ of $\Varepsilon$ and $\Upsilon$ as $\Varepsilon,\Upsilon=\varepsilon_1,\dots,\varepsilon_m,\upsilon_1,\dots,\upsilon_n$.
Note that the concatenation is associative.%
\footnote{Several simultaneous applications of the concatenation will be written without parentheses.}
Let $t\in \mi{Term}_{\mc L}$, $\phi\in \mi{Form}_{\mc L}$, $T\subseteq_{\mc F} \mi{Form}_{\mc L}$.
We define the size $|t|$ of $t$ by recursion on the structure of $t$ as follows:
\begin{alignat*}{1}
|t| &= \left\{\begin{array}{ll}
              1                    &\ \text{\it if}\ t\in \mi{Var}_{\mc L}, \\[1mm]
              1+\sum_{i=1}^n |t_i| &\ \text{\it if}\ t=f(t_1,\dots,t_n), f\in \mi{Func}_{\mc L}, t_i\in \mi{Term}_{\mc L};
              \end{array}
       \right. \\[1mm]
    &\geq 1.
\end{alignat*}
Subsequently, we define the size $|\phi|$ of $\phi$ by recursion on the structure of $\phi$ as follows:
\begin{alignat*}{1}
|\phi| &= \left\{\begin{array}{ll}
                 1+\sum_{i=1}^n |t_i| &\ \text{\it if}\ \phi=p(t_1,\dots,t_n), p\in \mi{Pred}_{\mc L}, t_i\in \mi{Term}_{\mc L}, \\[1mm]
                 1                    &\ \text{\it if}\ \phi\in \{\gz,\gu\}\cup \overline{C}_{\mc L}, \\[1mm]
                 1+|\phi_1|           &\ \text{\it if}\ \phi=\diamond \phi_1, \phi_1\in \mi{Form}_{\mc L}, \diamond\in \{\neg,\del\}, \\[1mm] 
                 1+|\phi_1|+|\phi_2|  &\ \text{\it if}\ \phi=\phi_1\diamond \phi_2, \phi_i\in \mi{Form}_{\mc L}, \diamond\in \{\wedge,\swedge,\vee,\rightarrow,\leftrightarrow,\geql,\gleq,\gle\}, \\[1mm]
                 2+|\phi_1|           &\ \text{\it if}\ \phi=Q x\, \phi_1, Q\in \{\forall,\exists\}, \phi_1\in \mi{Form}_{\mc L};
                 \end{array}
          \right. \\[1mm]
       &\geq 1.
\end{alignat*}
The size $|T|$ of $T$ is defined as $|T|=\sum_{\phi\in T} |\phi|$.
By $\mi{atoms}(\phi)\subseteq \mi{Atom}_{\mc L}$ we denote the set of all atoms of ${\mc L}$ occurring in $\phi$.
By $\mi{varseq}(\phi)$, $\mi{vars}(\mi{varseq}(\phi))=\mi{vars}(\phi)$, we denote the sequence of all variables of ${\mc L}$ occurring in $\phi$ which is built up via the left-right preorder traversal of $\phi$.
For example, $\mi{varseq}(\exists w\, (\forall x\, p(x,x,z)\vee \exists y\, q(x,y,z)))=w,x,x,x,z,y,x,y,z$ and $|w,x,x,x,z,y,x,y,z|=9$. 
A sequence of variables will often be denoted as $\bar{x}$, $\bar{y}$, $\bar{z}$, etc.
Let $Q\in \{\forall,\exists\}$ and $\bar{x}=x_1,\dots,x_n$ be a sequence of variables of ${\mc L}$.
We denote $Q \bar{x}\, \phi=Q x_1\dots Q x_n\, \phi$.
Let $I\subseteq_{\mc F} \mbb{N}$ and $\varepsilon_i$, $i\in I$, be expressions.
We denote $\big\langle \{(i,\varepsilon_i) \,|\, i\in I\}\big\rangle=\varepsilon_{j_1},\dots,\varepsilon_{j_\kappa}$ such that $I=\{j_1,\dots,j_\kappa\}$, and for all $1\leq k<\kappa$, $j_k<j_{k+1}$.
For example, $\big\langle \{(5,\varepsilon_5),(2,\varepsilon_2),(7,\varepsilon_7),(4,\varepsilon_4)\}\big\rangle=\varepsilon_2,\varepsilon_4,\varepsilon_5,\varepsilon_7$.

Product logic is interpreted by the standard $\bs{\Pi}$-algebra augmented with operators $\feql$, $\fleq$, $\fle$, $\fdel$ for the connectives $\geql$, $\gleq$, $\gle$, $\del$, respectively.
\begin{equation*}
\bs{\Pi}=([0,1],\leq,\fvee,\fwedge,\fswedge,\frightarrow,\fcoml,\feql,\fleq,\fle,\fdel,0,1)
\end{equation*}
where $\fvee$ ($\fwedge$) denotes the supremum (infimum) operator on $[0,1]$;
the unary operators $\fcoml$, $\fdel$, and the binary ones $\frightarrow$, $\feql$, $\fle$ on $[0,1]$ are defined as follows:
\begin{alignat*}{2}
a\frightarrow b &= \left\{\begin{array}{ll}
                          1           &\ \text{\it if}\ a\leq b, \\[1mm]
                          \frac{b}{a} &\ \text{\it else};
                          \end{array}
                   \right. 
& 
\fcom{a}        &= \left\{\begin{array}{ll}
                          1 &\ \text{\it if}\ a=0, \\[1mm]
                          0 &\ \text{\it else};
                          \end{array}
                   \right. 
\\[1mm]
a\feql b        &= \left\{\begin{array}{ll}
                          1 &\ \text{\it if}\ a=b, \\[1mm]
                          0 &\ \text{\it else};
                          \end{array}
                   \right. 
& \qquad
a\fleq b        &= \left\{\begin{array}{ll}
                          1 &\ \text{\it if}\ a\leq b, \\[1mm]
                          0 &\ \text{\it else};
                          \end{array}
                   \right. 
\\[1mm]
a\fle b         &= \left\{\begin{array}{ll}
                          1 &\ \text{\it if}\ a<b, \\[1mm]
                          0 &\ \text{\it else};
                          \end{array}
                   \right. 
& 
\fdel a         &= \left\{\begin{array}{ll}
                          1 &\ \text{\it if}\ a=1, \\[1mm]
                          0 &\ \text{\it else}.
                          \end{array}
                   \right.
\end{alignat*}
Recall that $\bs{\Pi}$ is a complete linearly ordered lattice algebra;
$\fvee$ ($\fwedge$) is commutative, associative, idempotent, monotone; $0$ ($1$) is its neutral element; 
the multiplication $t$-norm $\fswedge$ is commutative, associative, monotone; $1$ is its neutral element;
the residuum operator $\frightarrow$ of $\fswedge$ satisfies the condition of residuation:
\begin{equation}
\label{eq0a}
\text{for all}\ a, b, c\in \bs{\Pi},\ a\fswedge b\leq c\ \text{if and only if}\ a\leq b\frightarrow c;
\end{equation}
G\"{o}del negation $\fcoml$ satisfies the condition:
\begin{equation}
\label{eq0b}
\text{for all}\ a\in \bs{\Pi},\ \fcom{a}=a\frightarrow 0;
\end{equation}
the order operator $\fleq$ satisfies the conditions:
\begin{alignat}{1}
\label{eq0k}
& \text{for all}\ a, b\in \bs{\Pi},\ a\fleq b=a\fle b\fvee a\feql b, \\
\ctag{ceq0kk}{({\it Antisymmetry})}
& \phantom{\text{for all}\ a, b\in \bs{\Pi},\ \mbox{}}
                                     a\fleq b\fwedge b\fleq a=a\feql b;
\end{alignat}
the projection operator $\fdel$ satisfies the condition:%
\footnote{We assume a decreasing operator precedence: $\fcoml$, $\fdel$, $\fswedge$, $\feql$, $\fleq$, $\fle$, $\fwedge$, $\fvee$, $\frightarrow$.}
\begin{equation}
\label{eq0kkk}   
\text{for all}\ a\in \bs{\Pi},\ \fdel a=a\feql 1.
\end{equation}

An interpretation ${\mc I}$ of ${\mc L}$ is a triple $\big({\mc U}_{\mc I},\{f^{\mc I} \,|\, f\in \mi{Func}_{\mc L}\},\{p^{\mc I} \,|\, p\in \mi{Pred}_{\mc L}\}\big)$ defined as follows: 
${\mc U}_{\mc I}\neq \emptyset$ is the universum of ${\mc I}$;
every $f\in \mi{Func}_{\mc L}$ is interpreted as a function $f^{\mc I} : {\mc U}_{\mc I}^{\mi{ar}_{\mc L}(f)}\longrightarrow {\mc U}_{\mc I}$;
every $p\in \mi{Pred}_{\mc L}$ is interpreted as a $[0,1]$-relation $p^{\mc I} : {\mc U}_{\mc I}^{\mi{ar}_{\mc L}(p)}\longrightarrow [0,1]$.
A variable assignment $e$ in ${\mc I}$ is a mapping $e : \mi{Var}_{\mc L}\longrightarrow {\mc U}_{\mc I}$. 
We denote the set of all variable assignments in ${\mc I}$ as ${\mc S}_{\mc I}$.
Note that ${\mc S}_{\mc I}\neq \emptyset$.
Let ${\mc I}$ be an interpretation of ${\mc L}$, $e\in {\mc S}_{\mc I}$, $u\in {\mc U}_{\mc I}$.
A variant $e[x/u]\in {\mc S}_{\mc I}$ of $e$ with respect to $x$ and $u$ is defined as follows:
\begin{equation*}
e[x/u](z)=\left\{\begin{array}{ll}
                 u    &\ \text{\it if}\ z=x, \\[1mm]
                 e(z) &\ \text{\it else}.
                 \end{array}
          \right.
\end{equation*}  
We define the value $\|t\|_e^{\mc I}$ of $t$ in ${\mc I}$ with respect to $e$ by recursion on the structure of $t$ as follows:
\begin{alignat*}{1}
\|t\|_e^{\mc I} &= \left\{\begin{array}{ll}
                          e(t)                                                 &\ \text{\it if}\ t\in \mi{Var}_{\mc L}, \\[1mm]
                          f^{\mc I}(\|t_1\|_e^{\mc I},\dots,\|t_n\|_e^{\mc I}) &\ \text{\it if}\ t=f(t_1,\dots,t_n), f\in \mi{Func}_{\mc L}, t_i\in \mi{Term}_{\mc L};
                          \end{array}
                   \right. \\[1mm]
                &\in {\mc U}_{\mc I}.
\end{alignat*}
We define the value $\|\bar{x}\|_e^{\mc I}$ of $\bar{x}$ in ${\mc I}$ with respect to $e$ as $\|\bar{x}\|_e^{\mc I}=e(x_1),\dots,e(x_n)\in {\mc U}_{\mc I}^n$.
We define the truth value $\|\phi\|_e^{\mc I}$ of $\phi$ in ${\mc I}$ with respect to $e$ by recursion on the structure of $\phi$ as follows:
\begin{alignat*}{1}
\|\phi\|_e^{\mc I} &= \left\{\begin{array}{ll}
                             p^{\mc I}(\|t_1\|_e^{\mc I},\dots,\|t_n\|_e^{\mc I})           &\ \text{\it if}\ \phi=p(t_1,\dots,t_n), p\in \mi{Pred}_{\mc L}, t_i\in \mi{Term}_{\mc L}, \\[1mm]
                             0                                                              &\ \text{\it if}\ \phi=\gz, \\[1mm]
                             1                                                              &\ \text{\it if}\ \phi=\gu, \\[1mm]
                             \underline{\phi}                                               &\ \text{\it if}\ \phi\in \overline{C}_{\mc L}, \\[1mm]
                             \fcomd{\|\phi_1\|_e^{\mc I}}                                   &\ \text{\it if}\ \phi=\neg \phi_1, \phi_1\in \mi{Form}_{\mc L}, \\[1mm]
                             \fdel \|\phi_1\|_e^{\mc I}                                     &\ \text{\it if}\ \phi=\del \phi_1, \phi_1\in \mi{Form}_{\mc L}, \\[1mm]
                             \|\phi_1\|_e^{\mc I}\fdiamond \|\phi_2\|_e^{\mc I}             &\ \text{\it if}\ \phi=\phi_1\diamond \phi_2, \phi_i\in \mi{Form}_{\mc L}, \\
                                                                                            &\ \phantom{\text{\it if}\ \phi=\phi_1\diamond \phi_2, \mbox{}} 
                                                                                                                                          \diamond\in \{\wedge,\swedge,\vee,\rightarrow,\geql,\gleq,\gle\}, \\[1mm]
                             (\|\phi_1\|_e^{\mc I}\frightarrow \|\phi_2\|_e^{\mc I})\fwedge 
                             (\|\phi_2\|_e^{\mc I}\frightarrow \|\phi_1\|_e^{\mc I})        &\ \text{\it if}\ \phi=\phi_1\leftrightarrow \phi_2, \phi_i\in \mi{Form}_{\mc L}, \\[1mm]
                             \bigfwedge_{u\in {\mc U}_{\mc I}} \|\phi_1\|_{e[x/u]}^{\mc I}  &\ \text{\it if}\ \phi=\forall x\, \phi_1, \phi_1\in \mi{Form}_{\mc L}, \\[1mm]
                             \bigfvee_{u\in {\mc U}_{\mc I}} \|\phi_1\|_{e[x/u]}^{\mc I}    &\ \text{\it if}\ \phi=\exists x\, \phi_1, \phi_1\in \mi{Form}_{\mc L};
                             \end{array}
                      \right. \\[1mm]
                   &\in [0,1].
\end{alignat*}
Let $\phi$ be closed.
Note that for all $e, e'\in {\mc S}_{\mc I}$, $\|\phi\|_e^{\mc I}=\|\phi\|_{e'}^{\mc I}$.
We denote $\|\phi\|^{\mc I}=\|\phi\|_e^{\mc I}$.

Let ${\mc L}'$ be a first-order language, and ${\mc I}'$ be an interpretation of ${\mc L}'$.
${\mc L}'$ is an expansion of ${\mc L}$ iff $\mi{Func}_{{\mc L}'}\supseteq \mi{Func}_{\mc L}$ and $\mi{Pred}_{{\mc L}'}\supseteq \mi{Pred}_{\mc L}$;
on the other side, ${\mc L}$ is a reduct of ${\mc L}'$.
${\mc I}'$ is an expansion of ${\mc I}$ to ${\mc L}'$ iff ${\mc L}'$ is an expansion of ${\mc L}$, ${\mc U}_{{\mc I}'}={\mc U}_{\mc I}$,
for all $f\in \mi{Func}_{\mc L}$, $f^{{\mc I}'}=f^{\mc I}$,
for all $p\in \mi{Pred}_{\mc L}$, $p^{{\mc I}'}=p^{\mc I}$;
on the other side, ${\mc I}$ is a reduct of ${\mc I}'$ to ${\mc L}$, in symbols ${\mc I}={\mc I}'|_{\mc L}$.

A theory of ${\mc L}$ is a set of formulae of ${\mc L}$.
$\phi$ is true in ${\mc I}$ with respect to $e$, written as ${\mc I}\models_e \phi$, iff $\|\phi\|_e^{\mc I}=1$.
${\mc I}$ is a model of $\phi$, in symbols ${\mc I}\models \phi$, iff, for all $e\in {\mc S}_{\mc I}$, ${\mc I}\models_e \phi$.
Let $\phi'\in \mi{Form}_{\mc L}$ and $T\subseteq \mi{Form}_{\mc L}$.
We define $\mi{atoms}(T)=\bigcup_{\phi\in T} \mi{atoms}(\phi)\subseteq \mi{Atom}_{\mc L}$.
${\mc I}$ is a model of $T$, in symbols ${\mc I}\models T$, iff, for all $\phi\in T$, ${\mc I}\models \phi$.
$\phi$ is a logically valid formula iff, for every interpretation ${\mc I}$ of ${\mc L}$, ${\mc I}\models \phi$.
$\phi$ is equivalent to $\phi'$, in symbols $\phi\eqvl \phi'$, iff, for every interpretation ${\mc I}$ of ${\mc L}$ and $e\in {\mc S}_{\mc I}$, $\|\phi\|_e^{\mc I}=\|\phi'\|_e^{\mc I}$.

\section{Translation to clausal form}
\label{S3}

In this section, we propose translation to clausal form.
For propositional G\"{o}del logic, we have examined in \cite{Guller2010} how a formula can be converted to an equivalent conjunctive normal form ({\it CNF}).
If the distributivity law is applied without any restriction during such a conversion, the size of the output {\it CNF} may grow exponentially with the size of the input formula.
The growth can be prevented by interpolation: 
subformulae are named by new atoms, and the meaning of every new atom is fixed by a few additional clauses.
The price to be paid is that the output is no longer equivalent to the input formula, but only equisatisfiable to it.
This technique of renaming subformulae is well known from classical and many-valued logics \cite{Tse70,PLGR86,Boy92,Hah94b,NOROWE98,She04}, and
we have already used it for first-order G\"{o}del logic with truth constants in \cite{Guller2019b}.

We now adapt the translation to first-order Product logic.
In comparison with G\"{o}del logic, two changes are needed.
Firstly, $\varepsilon_1$ and $\varepsilon_2$ in an order literal $\varepsilon_1\diamond \varepsilon_2$ may be conjunctions of powers, not only atoms, quantified atoms, or truth constants, 
since the strong conjunction is interpreted by the product $t$-norm, which is not idempotent.
Secondly, besides $\geql$ and $\gle$, we admit the connective $\gleq$ in order literals.
The new atoms contain the variables of the input formula as arguments, and
the size of the output order clausal theory is at most quadratic in the size of the input formula (Lemma \ref{le1}).
We develop a fragment of order clauses for Product logic in a gradual way.

At first, we introduce a notion of quantified atom.
Let $a\in \mi{Form}_{\mc L}$.
$a$ is a quantified atom of ${\mc L}$ iff $a=Q x\, p(t_0,\dots,t_n)$, $Q\in \{\forall,\exists\}$, $x\in \mi{vars}(p(t_0,\dots,t_n))$, $p\in \mi{Pred}_{\mc L}$, $t_i\in \mi{Term}_{\mc L}$,
for all $i\leq n$, either $t_i=x$ or $x\not\in \mi{vars}(t_i)$.
Note that $\mi{freevars}(Q x\, p(t_0,\dots,t_n))=\mi{vars}(p(t_0,\dots,t_n))-\{x\}$, $\mi{boundvars}(Q x\, p(t_0,\dots,t_n))=\{x\}$, 
$\mi{freevars}(Q x\, p(t_0,\dots,t_n))\cap \mi{boundvars}(Q x\, p(t_0,\dots,t_n))=(\mi{vars}(p(t_0,\dots,t_n))-\{x\})\cap \{x\}=\emptyset$.
$\mi{QAtom}_{\mc L}\subseteq \mi{Form}_{\mc L}$ denotes the set of all quantified atoms of ${\mc L}$.
$\mi{GQAtom}_{\mc L}\subseteq \mi{QAtom}_{\mc L}$ denotes the set of all closed quantified atoms of ${\mc L}$.
Let $p(t_1,\dots,t_n)\in \mi{Atom}_{\mc L}$, $c\in \{\gz,\gu\}\cup \overline{C}_{\mc L}$, $Q x\, q(t_0,\dots,t_n)\in \mi{QAtom}_{\mc L}$, $t_i\in \mi{Term}_{\mc L}$.
We denote
\begin{alignat*}{1}
\mi{freetermseq}(p(t_1,\dots,t_n))       &= t_1,\dots,t_n, \\
\mi{freetermseq}(c)                      &= \emptyseq, \\
\mi{freetermseq}(Q x\, q(t_0,\dots,t_n)) &= \big\langle \{(i,t_i) \,|\, i\leq n, x\not\in \mi{vars}(t_i)\}\big\rangle, \\
\mi{boundindset}(Q x\, q(t_0,\dots,t_n)) &= \{i \,|\, i\leq n, t_i=x\}.
\end{alignat*}
Note that $\mi{freevars}(Q x\, q(t_0,\dots,t_n))=\mi{vars}(\mi{freetermseq}(Q x\, q(t_0,\dots,t_n)))$ and $\mi{boundindset}(Q x\, q(t_0,\dots,t_n))\neq \emptyset$.
We next introduce a notion of power of atom or intermediate truth constant or quantified atom of ${\mc L}$ and a notion of conjunction of such powers.
Let $r\in \mbb{Q}^+$ and $a\in \mi{Atom}_{\mc L}\cup \overline{C}_{\mc L}\cup \mi{QAtom}_{\mc L}$.
An $r$th power of $a$ ($a$ raised to the power of $r$) is a pair $(a,r)$, written as $a^r$.
A power $a^1$ is denoted as $a$; if it does not cause the ambiguity with the denotation of the single $a$ in a given context.
The set of all powers of atoms or intermediate truth constants or quantified atoms of ${\mc L}$ is designated as $\mi{Pow}_{\mc L}$.
The set of all powers of closed atoms or intermediate truth constants or closed quantified atoms of ${\mc L}$ is designated as $\mi{GPow}_{\mc L}\subseteq \mi{Pow}_{\mc L}$.
Let $a^r\in \mi{Pow}_{\mc L}$, $r=\frac{s_1}{s_2}$, $s_1, s_2\geq 1$, $\mi{gcd}(s_1,s_2)=1$, ${\mc I}$ be an interpretation of ${\mc L}$, $e\in {\mc S}_{\mc I}$.
We define 
\begin{alignat*}{1}
\mi{atoms}(a^r)  &= \left\{\begin{array}{ll}
                           \{a\}     &\ \text{\it if}\ a\in \mi{Atom}_{\mc L}, \\[1mm]
                           \emptyset &\ \text{\it else};
                           \end{array}
                    \right. \\[1mm]
                 &\subseteq \mi{Atom}_{\mc L}; \\[1mm] 
\mi{qatoms}(a^r) &= \left\{\begin{array}{ll}
                           \{a\}     &\ \text{\it if}\ a\in \mi{QAtom}_{\mc L}, \\[1mm]
                           \emptyset &\ \text{\it else};
                           \end{array}
                    \right. \\[1mm]
                 &\subseteq \mi{QAtom}_{\mc L}.
\end{alignat*}
The truth value $\|a^r\|_e^{\mc I}$ of $a^r$ in ${\mc I}$ with respect to $e$ is defined as follows:
\begin{equation*}
\|a^r\|_e^{\mc I}=\left(\|a\|_e^{\mc I}\right)^r\in [0,1].
\end{equation*}
We define the size $|a^r|$ of $a^r$ as $|a^r|=|a|+s_1\cdot s_2\geq 2$.
A conjunction $\Cn$ of powers of atoms or intermediate truth constants or quantified atoms of ${\mc L}$ is a non-empty finite subset of $\mi{Pow}_{\mc L}$ such that 
for all $a_1^{r_1}, a_2^{r_2}\in \Cn$, $a_i\in \mi{Atom}_{\mc L}\cup \overline{C}_{\mc L}\cup \mi{QAtom}_{\mc L}$, $r_i\in \mbb{Q}^+$, satisfying $a_1^{r_1}\neq a_2^{r_2}$, $a_1\neq a_2$.
$\{a_0^{r_0},\dots,a_n^{r_n}\}\subseteq \mi{Pow}_{\mc L}$, $a_i\in \mi{Atom}_{\mc L}\cup \overline{C}_{\mc L}\cup \mi{QAtom}_{\mc L}$, $r_i\in \mbb{Q}^+$, is written in the form $a_0^{r_0}\swedge\cdots\swedge a_n^{r_n}$.
$\{p\}\subseteq \mi{Pow}_{\mc L}$ is called unit and denoted as $p$; if it does not cause the ambiguity with the denotation of the single power $p$ in a given context.
The set of all conjunctions of powers of atoms or intermediate truth constants or quantified atoms of ${\mc L}$ is designated as $\mi{Conj}_{\mc L}$.
The set of all conjunctions of powers of closed atoms or intermediate truth constants or closed quantified atoms of ${\mc L}$ is designated as $\mi{GConj}_{\mc L}\subseteq \mi{Conj}_{\mc L}$.
Let $\Cn, \Cn_1, \Cn_2\in \mi{Conj}_{\mc L}$.
We define $\mi{atoms}(\Cn)=\bigcup_{p\in \Cn} \mi{atoms}(p)\subseteq \mi{Atom}_{\mc L}$ and
$\mi{qatoms}(\Cn)=\bigcup_{p\in \Cn} \mi{qatoms}(p)\subseteq \mi{QAtom}_{\mc L}$.
The truth value $\|\Cn\|_e^{\mc I}$ of $\Cn=a_0^{r_0}\swedge\cdots\swedge a_n^{r_n}$, $a_i\in \mi{Atom}_{\mc L}\cup \overline{C}_{\mc L}\cup \mi{QAtom}_{\mc L}$, $r_i\in \mbb{Q}^+$, 
in ${\mc I}$ with respect to $e$ is defined as follows:
\begin{equation*}
\|\Cn\|_e^{\mc I}=\|a_0^{r_0}\|_e^{\mc I}\fswedge\cdots\fswedge \|a_n^{r_n}\|_e^{\mc I}\in [0,1].    
\end{equation*}
We define the size $|\Cn|$ of $\Cn$ as $|\Cn|=\sum_{p\in \Cn} |p|\geq 2$.
We denote $a^r\swedge \Cn=\{a^r\}\cup \Cn$ such that $a\not\in \mi{atoms}(\Cn)$.
$\Cn_1$ is a subconjunction of $\Cn_2$, in symbols $\Cn_1\sqsubseteq \Cn_2$, iff, 
for all $a^{r_1}\in \Cn_1$, $a\in \mi{Atom}_{\mc L}\cup \overline{C}_{\mc L}\cup \mi{QAtom}_{\mc L}$, $r_1\in \mbb{Q}^+$, there exists $a^{r_2}\in \Cn_2$, $r_2\in \mbb{Q}^+$, such that $r_1\leq r_2$.
$\Cn_1$ is a proper subconjunction of $\Cn_2$, in symbols $\Cn_1\sqsubset \Cn_2$, iff $\Cn_1\sqsubseteq \Cn_2$ and $\Cn_1\neq \Cn_2$.
The relation $\sqsubseteq$ can be extended onto $\{\gz,\gu\}\cup \mi{Conj}_{\mc L}$ as follows:
\begin{alignat*}{1}
& \gz\sqsubseteq \gz; \\
& \gu\sqsubseteq \gu; \\
& \gu\sqsubseteq \Cn; \\
& \Cn_1\sqsubseteq \Cn_2\longleftrightarrow \Cn_1\sqsubseteq \Cn_2.
\end{alignat*}
$\Cn_1\sqsubset \Cn_2$ iff $\Cn_1\sqsubseteq \Cn_2$ and $\Cn_1\neq \Cn_2$.

We finally introduce order clauses in Product logic.
Let $\varepsilon, \varepsilon_1, \varepsilon_2\in \{\gz,\gu\}\cup \mi{Conj}_{\mc L}$, $\diamond\in \{\geql,\gleq,\gle\}$, $\diamond^\#\in \{\gleq,\gle\}$.
A literal of ${\mc L}$ is an expression of the form $\varepsilon_1\diamond \varepsilon_2$.
The set of all literals of ${\mc L}$ is designated as $\mi{Lit}_{\mc L}$.
The set of all closed literals of ${\mc L}$ is designated as $\mi{GLit}_{\mc L}\subseteq \mi{Lit}_{\mc L}$.
Let $l\in \mi{Lit}_{\mc L}$.
$l=\varepsilon_1\diamond \varepsilon_2$ is a pure literal of ${\mc L}$ iff, for both $i$, $\varepsilon_i\in \mi{Conj}_{\mc L}$; $l$ does not contain $\gz$ and $\gu$.
The set of all pure literals of ${\mc L}$ is designated as $\mi{PurLit}_{\mc L}\subseteq \mi{Lit}_{\mc L}$.
We define
\begin{alignat*}{1}
\mi{atoms}(\varepsilon)  &= \left\{\begin{array}{ll}
                                   \emptyset               &\ \text{\it if}\ \varepsilon\in \{\gz,\gu\}, \\[1mm]
                                   \mi{atoms}(\varepsilon) &\ \text{\it if}\ \varepsilon\in \mi{Conj}_{\mc L};
                                   \end{array}
                            \right. \\[1mm]
                         &\subseteq \mi{Atom}_{\mc L}; \\[1mm]
\mi{qatoms}(\varepsilon) &= \left\{\begin{array}{ll}
                                   \emptyset                &\ \text{\it if}\ \varepsilon\in \{\gz,\gu\}, \\[1mm]
                                   \mi{qatoms}(\varepsilon) &\ \text{\it if}\ \varepsilon\in \mi{Conj}_{\mc L};
                                   \end{array}
                            \right. \\[1mm]
                         &\subseteq \mi{QAtom}_{\mc L}; \\[1mm]
\mi{atoms}(l)            &= \mi{atoms}(\varepsilon_1)\cup \mi{atoms}(\varepsilon_2)\ \text{\it if}\ l=\varepsilon_1\diamond \varepsilon_2; \\
                         &\subseteq \mi{Atom}_{\mc L}; \\[1mm]
\mi{qatoms}(l)           &= \mi{qatoms}(\varepsilon_1)\cup \mi{qatoms}(\varepsilon_2)\ \text{\it if}\ l=\varepsilon_1\diamond \varepsilon_2; \\
                         &\subseteq \mi{QAtom}_{\mc L}.
\end{alignat*}
The truth value $\|l\|_e^{\mc I}$ of $l=\varepsilon_1\diamond \varepsilon_2$ in ${\mc I}$ with respect to $e$ is defined by $\|l\|_e^{\mc I}=\|\varepsilon_1\|_e^{\mc I}\fdiamond \|\varepsilon_2\|_e^{\mc I}\in [0,1]$.
An order literal of ${\mc L}$ is a pair either $(\geql,\{\varepsilon_1,\varepsilon_2\})$, written as $\varepsilon_1\geql \varepsilon_2$, 
or $(\diamond^\#,(\varepsilon_1,\varepsilon_2))$, written as $\varepsilon_1\diamond^\# \varepsilon_2$.
Note that $\varepsilon_1\geql \varepsilon_2=\varepsilon_2\geql \varepsilon_1=(\geql,\{\varepsilon_1,\varepsilon_2\})$, and if $\varepsilon_1=\varepsilon_2$, 
$\varepsilon_1\geql \varepsilon_2=(\geql,\{\varepsilon_1\})$.
The set of all order literals of ${\mc L}$ is designated as $\mi{OrdLit}_{\mc L}$.
The set of all closed order literals of ${\mc L}$ is designated as $\mi{GOrdLit}_{\mc L}\subseteq \mi{OrdLit}_{\mc L}$.
Let $l\in \mi{OrdLit}_{\mc L}$.
$l=\varepsilon_1\diamond \varepsilon_2$ is a pure order literal of ${\mc L}$ iff, for both $i$, $\varepsilon_i\in \mi{Conj}_{\mc L}$; $l$ does not contain $\gz$ and $\gu$.
The set of all pure order literals of ${\mc L}$ is designated as $\mi{PurOrdLit}_{\mc L}\subseteq \mi{OrdLit}_{\mc L}$.
If $l=\varepsilon_1\geql \varepsilon_2$, then we denote $\langle l\rangle=\varepsilon_1\geql \varepsilon_2\in \mi{Lit}_{\mc L}$ or $\langle l\rangle=\varepsilon_2\geql \varepsilon_1\in \mi{Lit}_{\mc L}$.
If $l=\varepsilon_1\diamond^\# \varepsilon_2$, then we denote $\langle l\rangle=\varepsilon_1\diamond^\# \varepsilon_2\in \mi{Lit}_{\mc L}$.
We define
\begin{alignat*}{1}
\mi{atoms}(\varepsilon)  &= \left\{\begin{array}{ll}
                                   \emptyset               &\ \text{\it if}\ \varepsilon\in \{\gz,\gu\}, \\[1mm]
                                   \mi{atoms}(\varepsilon) &\ \text{\it if}\ \varepsilon\in \mi{Conj}_{\mc L};
                                   \end{array}
                            \right. \\[1mm]
                         &\subseteq \mi{Atom}_{\mc L}; \\[1mm]
\mi{qatoms}(\varepsilon) &= \left\{\begin{array}{ll}
                                   \emptyset                &\ \text{\it if}\ \varepsilon\in \{\gz,\gu\}, \\[1mm]
                                   \mi{qatoms}(\varepsilon) &\ \text{\it if}\ \varepsilon\in \mi{Conj}_{\mc L};
                                   \end{array}
                            \right. \\[1mm]
                         &\subseteq \mi{QAtom}_{\mc L}; \\[1mm]
\mi{atoms}(l)            &= \mi{atoms}(\varepsilon_1)\cup \mi{atoms}(\varepsilon_2)\ \text{\it if}\ l=\varepsilon_1\diamond \varepsilon_2; \\
                         &\subseteq \mi{Atom}_{\mc L}; \\[1mm]
\mi{qatoms}(l)           &= \mi{qatoms}(\varepsilon_1)\cup \mi{qatoms}(\varepsilon_2)\ \text{\it if}\ l=\varepsilon_1\diamond \varepsilon_2; \\
                         &\subseteq \mi{QAtom}_{\mc L}.
\end{alignat*}
The truth value $\|l\|_e^{\mc I}$ of $l=\varepsilon_1\diamond \varepsilon_2$ in ${\mc I}$ with respect to $e$ is defined by $\|l\|_e^{\mc I}=\|\varepsilon_1\|_e^{\mc I}\fdiamond \|\varepsilon_2\|_e^{\mc I}\in [0,1]$.
Note that $\feql$ is commutative and $\|\varepsilon_1\|_e^{\mc I}\feql \|\varepsilon_2\|_e^{\mc I}=\|\varepsilon_2\|_e^{\mc I}\feql \|\varepsilon_1\|_e^{\mc I}$.
$l$ is true in ${\mc I}$ with respect to $e$, written as ${\mc I}\models_e l$, iff $\|l\|_e^{\mc I}=1$.
Note that ${\mc I}\models_e l$ if and only if 
either $l=\varepsilon_1\geql \varepsilon_2$, $\|l\|_e^{\mc I}=\|\varepsilon_1\geql \varepsilon_2\|_e^{\mc I}=\|\varepsilon_1\|_e^{\mc I}\feql \|\varepsilon_2\|_e^{\mc I}=1$, 
$\|\varepsilon_1\|_e^{\mc I}=\|\varepsilon_2\|_e^{\mc I}$, 
or $l=\varepsilon_1\gleq \varepsilon_2$, $\|l\|_e^{\mc I}=\|\varepsilon_1\gleq \varepsilon_2\|_e^{\mc I}=\|\varepsilon_1\|_e^{\mc I}\fleq \|\varepsilon_2\|_e^{\mc I}=1$, 
$\|\varepsilon_1\|_e^{\mc I}\leq \|\varepsilon_2\|_e^{\mc I}$, 
or $l=\varepsilon_1\gle \varepsilon_2$, $\|l\|_e^{\mc I}=\|\varepsilon_1\gle \varepsilon_2\|_e^{\mc I}=\|\varepsilon_1\|_e^{\mc I}\fle \|\varepsilon_2\|_e^{\mc I}=1$, 
$\|\varepsilon_1\|_e^{\mc I}<\|\varepsilon_2\|_e^{\mc I}$.
We define the size $|l|$ of $l=\varepsilon_1\diamond \varepsilon_2$ as $|l|=1+|\varepsilon_1|+|\varepsilon_2|\geq 3$.
An (closed, pure) order clause of ${\mc L}$ is a finite subset of $\mi{OrdLit}_{\mc L}$ ($\mi{GOrdLit}_{\mc L}$, $\mi{PurOrdLit}_{\mc L}$).
$\{l_0,\dots,l_n\}\subseteq \mi{OrdLit}_{\mc L}$ is written in the form $l_0\vee\cdots\vee l_n$.
$\emptyset\subseteq \mi{OrdLit}_{\mc L}$ is called the empty order clause and denoted as $\square$.
$\{l\}\subseteq \mi{OrdLit}_{\mc L}$ is called unit and denoted as $l$; if it does not cause the ambiguity with the denotation of the single order literal $l$ in a given context.
The set of all (closed, pure) order clauses of ${\mc L}$ is designated as $\mi{OrdCl}_{\mc L}$ ($\mi{GOrdCl}_{\mc L}$, $\mi{PurOrdCl}_{\mc L}$).
Note that $\mi{GOrdCl}_{\mc L}, \mi{PurOrdCl}_{\mc L}\subseteq \mi{OrdCl}_{\mc L}$.
Let $l_0,\dots,l_n\in \mi{OrdLit}_{\mc L}$ and $C, C'\in \mi{OrdCl}_{\mc L}$.
We define $\mi{atoms}(C)=\bigcup_{l\in C} \mi{atoms}(l)\subseteq \mi{Atom}_{\mc L}$ and
$\mi{qatoms}(C)=\bigcup_{l\in C} \mi{qatoms}(l)\subseteq \mi{QAtom}_{\mc L}$.
We define the size $|C|$ of $C$ as $|C|=\sum_{l\in C} |l|$.
We denote $l_0\vee\cdots\vee l_n\vee C=\{l_0,\dots,l_n\}\cup C$ such that for all $i, i'\leq n$ satisfying $i\neq i'$, $l_i\not\in C$ and $l_i\neq l_{i'}$.
We denote $C\vee C'=C\cup C'$.
$C$ is a subclause of $C'$, in symbols $C\sqsubseteq C'$, iff $C\subseteq C'$.
An (closed, pure) order clausal theory of ${\mc L}$ is a subset of $\mi{OrdCl}_{\mc L}$ ($\mi{GOrdCl}_{\mc L}$, $\mi{PurOrdCl}_{\mc L}$).
A unit order clausal theory of ${\mc L}$ is a subset of $\mi{OrdCl}_{\mc L}$ consisting of unit order clauses.

Let $\phi, \phi'\in \mi{Form}_{\mc L}$, $T, T'\subseteq \mi{Form}_{\mc L}$, $S, S'\subseteq \mi{OrdCl}_{\mc L}$.
We define $\mi{atoms}(S)=\bigcup_{C\in S} \mi{atoms}(C)\subseteq \mi{Atom}_{\mc L}$ and
$\mi{qatoms}(S)=\bigcup_{C\in S} \mi{qatoms}(C)\subseteq \mi{QAtom}_{\mc L}$.
$C$ is true in ${\mc I}$ with respect to $e$, written as ${\mc I}\models_e C$, iff there exists $l^*\in C$ such that ${\mc I}\models_e l^*$.
${\mc I}$ is a model of $C$, in symbols ${\mc I}\models C$, iff, for all $e\in {\mc S}_{\mc I}$, ${\mc I}\models_e C$.
${\mc I}$ is a model of $S$, in symbols ${\mc I}\models S$, iff, for all $C\in S$, ${\mc I}\models C$.
Let $\upsilon\in \{\phi,T,C,S\}$ and $\upsilon'\in \{\phi',T',C',S'\}$. 
$\upsilon'$ is a logical consequence of $\upsilon$, in symbols $\upsilon\models \upsilon'$, iff, for every interpretation ${\mc I}$ of ${\mc L}$, if ${\mc I}\models \upsilon$, then ${\mc I}\models \upsilon'$.
$\upsilon$ is satisfiable iff there exists an interpretation ${\mc I}^*$ of ${\mc L}$ such that ${\mc I}^*\models \upsilon$.
$\upsilon$ is unsatisfiable iff $\upsilon$ is not satisfiable.
Note that both $\square$ and $\square\in S$ are unsatisfiable.
$\upsilon$ is equisatisfiable to $\upsilon'$ iff $\upsilon$ is satisfiable if and only if $\upsilon'$ is satisfiable.
Let $S\subseteq_{\mc F} \mi{OrdCl}_{\mc L}$.
We define the size $|S|$ of $S$ as $|S|=\sum_{C\in S} |C|$.

We shall assume a fresh function symbol $\tilde{f}_0$ such that $\tilde{f}_0\not\in \mi{Func}_{\mc L}$.
We denote $\mbb{I}=\mbb{N}\times \mbb{N}$; $\mbb{I}$ will serve as a countably infinite index set.
We shall assume a countably infinite set of fresh predicate symbols $\tilde{\mbb{P}}=\{\tilde{p}_\mbbm{i} \,|\, \mbbm{i}\in \mbb{I}\}$ such that $\tilde{\mbb{P}}\cap \mi{Pred}_{\mc L}=\emptyset$.
The purpose of $\tilde{\mbb{P}}$ is as follows.
During translation to clausal form, we need to introduce fresh atoms, not occurring in the input of ${\mc L}$ and in previous intermediate results.

\subsection{A technical treatment}
\label{S3.2}

Translation of a formula or theory to clausal form is based on the following lemmata:

\begin{lemma}
\label{le111}
Let $n_\theta\in \mbb{N}$ and $\theta\in \mi{Form}_{\mc L}$.
There exists $\xi\in \mi{Form}_{\mc L}$ such that 
\begin{enumerate}[\rm (a)]
\item
$\xi\eqvl \theta$; 
\item 
$|\xi|\leq 2\cdot |\theta|$,
$\xi$ can be built up from $\theta$ via a postorder traversal of $\theta$ with $\#{\mc O}(\theta)\in O(|\theta|)$ and the time complexity in $O(|\theta|\cdot (\log (1+n_\theta)+\log |\theta|))$;
\item
$\xi$ does not contain $\neg$ and $\del$; 
\item
either $\xi\in \{\gz,\gu\}\cup \overline{C}_{\mc L}$, 
or for every subformula of $\xi$ of the form $\xi_1\diamond \xi_2$, $\xi_i\in \mi{Form}_{\mc L}$, $\diamond\in \{\wedge,\vee,\leftrightarrow,\gleq\}$, 
for both $i$, $\xi_i\neq \gz, \gu$, $\{\xi_1,\xi_2\}\not\subseteq \overline{C}_{\mc L}$, and
for every subformula of $\xi$ of the form $\xi_1\swedge \xi_2$, $\xi_i\in \mi{Form}_{\mc L}$, for both $i$, $\xi_i\neq \gz, \gu$, and
for every subformula of $\xi$ of the form $\xi_1\rightarrow \xi_2$, $\xi_i\in \mi{Form}_{\mc L}$, $\xi_1\neq \gz, \gu$, $\xi_2\neq \gu$, 
if $\xi_2=\gz$, $\xi_1\not\in \overline{C}_{\mc L}$,
if $\{\xi_1,\xi_2\}\subseteq \overline{C}_{\mc L}$, $\underline{\xi_1}>\underline{\xi_2}$, and
for every subformula of $\xi$ of the form $\xi_1\geql \xi_2$, $\xi_i\in \mi{Form}_{\mc L}$, $\xi_1\not\in \{\gz,\gu\}\cup \overline{C}_{\mc L}$, and
for every subformula of $\xi$ of the form $\xi_1\gle \xi_2$, $\xi_i\in \mi{Form}_{\mc L}$, $\xi_1\neq \gu$, $\xi_2\neq \gz$, $\{\xi_1,\xi_2\}\not\subseteq \{\gz,\gu\}\cup \overline{C}_{\mc L}$, and
for every subformula of $\xi$ of the form $Q x\, \xi_1$, $Q\in \{\forall,\exists\}$, $x\in \mi{Var}_{\mc L}$, $\xi_1\in \mi{Form}_{\mc L}$, $\xi_1\not\in \{\gz,\gu\}\cup \overline{C}_{\mc L}$;
\item
$\mi{tcons}(\xi)-\{\gz,\gu\}\subseteq \mi{tcons}(\theta)-\{\gz,\gu\}$.
\end{enumerate}
\end{lemma}

\begin{proof}
The proof is by induction on the structure of $\theta$ using (\ref{eq0b}), (\ref{eq0kkk}), the obvious simplification identities
over $\bs{\Pi}$ with respect to $0$, $1$, $\fvee$, $\fwedge$, $\fswedge$, $\frightarrow$, $\feql$, $\fleq$, and $\fle$
(e.g. $0\fvee a=a$, $1\fvee a=1$, $a\fvee a=a$; $a\fvee b=a$ iff $a\geq b$;
      $0\fwedge a=0$, $1\fwedge a=a$, $a\fwedge a=a$; $a\fwedge b=a$ iff $a\leq b$;
      $0\fswedge a=0$, $1\fswedge a=a$,
      $0\frightarrow a=1$, $1\frightarrow a=a$, $a\frightarrow 1=1$, $a\frightarrow a=1$; $a\frightarrow b=1$ iff $a\leq b$; $a\frightarrow 0=0$ iff $a>0$;
      $a\feql a=1$; $a\feql b=1$ iff $a=b$; $a\feql b=0$ iff $a\neq b$;
      $0\fleq a=1$, $1\fleq a=1\feql a$, $a\fleq 0=a\feql 0$, $a\fleq 1=1$, $a\fleq a=1$; $a\fleq b=1$ iff $a\leq b$; $a\fleq b=0$ iff $a>b$;
      $a\fle 0=0$, $1\fle a=0$, $a\fle a=0$; $a\fle b=1$ iff $a<b$; $a\fle b=0$ iff $a\geq b$; $a, b\in \bs{\Pi}$, etc.);
the postorder traversal of $\theta$ uses the input $\theta$ and the output $\xi$;
$|\xi|\underset{\text{(b)}}{\leq} 2\cdot |\theta|\in O(|\theta|)$,
$\#{\mc O}(\theta)\in O(|\theta|)$;
by (\ref{eq00t}) for $n_\theta$, $\theta$, $\emptyset$, $\xi$, $q=2$, and $r=1$,
the time complexity of the postorder traversal of $\theta$ is in $O(\#{\mc O}(\theta)\cdot (\log (1+n_\theta)+\log (\#{\mc O}(\theta)+|\theta|)))\subseteq O(|\theta|\cdot (\log (1+n_\theta)+\log |\theta|))$;
by (\ref{eq00s}) for $n_\theta$, $\theta$, $\emptyset$, $\xi$, $q=2$, and $r=1$,
the space complexity of the postorder traversal of $\theta$ is in $O((\#{\mc O}(\theta)+|\theta|)\cdot (\log (1+n_\theta)+\log |\theta|))\subseteq O(|\theta|\cdot (\log (1+n_\theta)+\log |\theta|))$.
\qed
\end{proof}

\begin{lemma}
\label{le11}
Let $n_\theta, j_\mbbm{i}\in \mbb{N}$, $\theta\in \mi{Form}_{\mc L}-\{\gz,\gu\}$, {\rm (c,d)} of Lemma \ref{le111} hold for $\theta$;
$\bar{x}$ be a sequence of variables of ${\mc L}$, $\mi{vars}(\theta)\subseteq \mi{vars}(\bar{x})$,
$\mbbm{i}=(n_\theta,j_\mbbm{i})\in \{(n_\theta,j) \,|\, j\in \mbb{N}\}\subseteq \mbb{I}$, $\tilde{p}_\mbbm{i}\in \tilde{\mbb{P}}$, $\mi{ar}(\tilde{f}_0)=\mi{ar}(\tilde{p}_\mbbm{i})=|\bar{x}|$.
There exist $n_J\geq j_\mbbm{i}$, $J=\{(n_\theta,j) \,|\, j_\mbbm{i}+1\leq j\leq n_J\}\subseteq \{(n_\theta,j) \,|\, j\in \mbb{N}\}\subseteq \mbb{I}$, $\mbbm{i}\not\in J$, 
$S\subseteq_{\mc F} \mi{OrdCl}_{{\mc L}\cup \{\tilde{p}_\mbbm{i}\}\cup \{\tilde{p}_\mbbm{j} \,|\, \mbbm{j}\in J\}}$ such that 
\begin{enumerate}[\rm (a)]
\item
$\mi{card}(J)\leq |\theta|-1$; 
\item
there exists an interpretation ${\mf A}$ of ${\mc L}\cup \{\tilde{p}_\mbbm{i}\}$ satisfying ${\mf A}\models \tilde{p}_\mbbm{i}(\bar{x})\leftrightarrow \theta\in \mi{Form}_{{\mc L}\cup \{\tilde{p}_\mbbm{i}\}}$ if and only if
there exists an interpretation ${\mf A}'$ of ${\mc L}\cup \{\tilde{p}_\mbbm{i}\}\cup \{\tilde{p}_\mbbm{j} \,|\, \mbbm{j}\in J\}$ satisfying ${\mf A}'\models S$;
${\mf A}={\mf A}'|_{{\mc L}\cup \{\tilde{p}_\mbbm{i}\}}$;
\item
$|S|\leq 25\cdot |\theta|\cdot (1+|\bar{x}|)$, 
$S$ can be built up from $\theta$ and $\tilde{f}_0(\bar{x})$ via a preorder traversal of $\theta$ with $\#{\mc O}(\theta,\tilde{f}_0(\bar{x}))\in O(|\theta|\cdot (1+|\bar{x}|))$; 
\item
for all $C\in S$, $\emptyset\neq \mi{preds}(C)\cap \tilde{\mbb{P}}\subseteq \{\tilde{p}_\mbbm{i}\}\cup \{\tilde{p}_\mbbm{j} \,|\, \mbbm{j}\in J\}$;
$\tilde{p}_\mbbm{i}(\bar{x})\geql \gu, \tilde{p}_\mbbm{i}(\bar{x})\gle \gu\not\in S$;
\item
$\mi{tcons}(S)-\{\gz,\gu\}=\mi{tcons}(\theta)-\{\gz,\gu\}$.
\end{enumerate}
\end{lemma}

\begin{proof}
The proof is by induction on the structure of $\theta$ using the binary and unary interpolation rules in Tables \ref{tab2}--\ref{tab3}, cf. Appendix, Subsections \ref{S7.1a} and \ref{S7.1b}.
\begin{table}
\caption{Binary interpolation rules for $\wedge$, $\swedge$, $\vee$, $\rightarrow$, and $\leftrightarrow$}
\label{tab2}
\begin{minipage}[t]{\linewidth}
\footnotesize
\begin{IEEEeqnarray}{*LL}
\hline \hline \notag \\[1mm]
\notag 
\text{\bf Case} & \\[1mm]
\hline \notag \\[2mm]
\label{eq0rr1+}
\text{\bmm $\theta=\theta_1\wedge \theta_2, \theta_i\in \mi{Form}_{\mc L}$} & 
\dfrac{\tilde{p}_\mbbm{i}(\bar{x})\leftrightarrow (\theta_1\wedge \theta_2)}
      {\left\{\begin{array}{l}
              \tilde{p}_{\mbbm{i}_1}(\bar{x})\gleq \tilde{p}_{\mbbm{i}_2}(\bar{x})\vee \tilde{p}_\mbbm{i}(\bar{x})\geql \tilde{p}_{\mbbm{i}_2}(\bar{x}), \\
              \tilde{p}_{\mbbm{i}_2}(\bar{x})\gle \tilde{p}_{\mbbm{i}_1}(\bar{x})\vee \tilde{p}_\mbbm{i}(\bar{x})\geql \tilde{p}_{\mbbm{i}_1}(\bar{x}), \\              
              \tilde{p}_{\mbbm{i}_1}(\bar{x})\leftrightarrow \theta_1, \tilde{p}_{\mbbm{i}_2}(\bar{x})\leftrightarrow \theta_2
              \end{array}\right\}} \\[2mm]
\IEEEeqnarraymulticol{2}{l}{
|\text{Consequent}|=12+8\cdot |\bar{x}|+|\tilde{p}_{\mbbm{i}_1}(\bar{x})\leftrightarrow \theta_1|+|\tilde{p}_{\mbbm{i}_2}(\bar{x})\leftrightarrow \theta_2|<} \notag \\
\IEEEeqnarraymulticol{2}{l}{
\phantom{|\text{Consequent}|=\mbox{}}
                    25\cdot (1+|\bar{x}|)+|\tilde{p}_{\mbbm{i}_1}(\bar{x})\leftrightarrow \theta_1|+|\tilde{p}_{\mbbm{i}_2}(\bar{x})\leftrightarrow \theta_2|} \notag \\[4mm]
\label{eq0rr11+}
\text{\bmm $\theta=\theta_1\swedge \theta_2, \theta_i\in \mi{Form}_{\mc L}$} & 
\dfrac{\tilde{p}_\mbbm{i}(\bar{x})\leftrightarrow (\theta_1\swedge \theta_2)}
      {\left\{\tilde{p}_\mbbm{i}(\bar{x})\geql \tilde{p}_{\mbbm{i}_1}(\bar{x})\swedge \tilde{p}_{\mbbm{i}_2}(\bar{x}), 
              \tilde{p}_{\mbbm{i}_1}(\bar{x})\leftrightarrow \theta_1, \tilde{p}_{\mbbm{i}_2}(\bar{x})\leftrightarrow \theta_2\right\}} \\[2mm]
\IEEEeqnarraymulticol{2}{l}{
|\text{Consequent}|=5+3\cdot |\bar{x}|+|\tilde{p}_{\mbbm{i}_1}(\bar{x})\leftrightarrow \theta_1|+|\tilde{p}_{\mbbm{i}_2}(\bar{x})\leftrightarrow \theta_2|<} \notag \\
\IEEEeqnarraymulticol{2}{l}{
\phantom{|\text{Consequent}|=\mbox{}}
                    25\cdot (1+|\bar{x}|)+|\tilde{p}_{\mbbm{i}_1}(\bar{x})\leftrightarrow \theta_1|+|\tilde{p}_{\mbbm{i}_2}(\bar{x})\leftrightarrow \theta_2|} \notag \\[4mm]
\label{eq0rr2+}
\text{\bmm $\theta=\theta_1\vee \theta_2, \theta_i\in \mi{Form}_{\mc L}$} & 
\dfrac{\tilde{p}_\mbbm{i}(\bar{x})\leftrightarrow (\theta_1\vee \theta_2)}
      {\left\{\begin{array}{l}
              \tilde{p}_{\mbbm{i}_1}(\bar{x})\gleq \tilde{p}_{\mbbm{i}_2}(\bar{x})\vee \tilde{p}_\mbbm{i}(\bar{x})\geql \tilde{p}_{\mbbm{i}_1}(\bar{x}), \\
              \tilde{p}_{\mbbm{i}_2}(\bar{x})\gle \tilde{p}_{\mbbm{i}_1}(\bar{x})\vee \tilde{p}_\mbbm{i}(\bar{x})\geql \tilde{p}_{\mbbm{i}_2}(\bar{x}), \\              
              \tilde{p}_{\mbbm{i}_1}(\bar{x})\leftrightarrow \theta_1, \tilde{p}_{\mbbm{i}_2}(\bar{x})\leftrightarrow \theta_2
              \end{array}\right\}} \\[2mm]
\IEEEeqnarraymulticol{2}{l}{
|\text{Consequent}|=12+8\cdot |\bar{x}|+|\tilde{p}_{\mbbm{i}_1}(\bar{x})\leftrightarrow \theta_1|+|\tilde{p}_{\mbbm{i}_2}(\bar{x})\leftrightarrow \theta_2|<} \notag \\
\IEEEeqnarraymulticol{2}{l}{
\phantom{|\text{Consequent}|=\mbox{}}
                    25\cdot (1+|\bar{x}|)+|\tilde{p}_{\mbbm{i}_1}(\bar{x})\leftrightarrow \theta_1|+|\tilde{p}_{\mbbm{i}_2}(\bar{x})\leftrightarrow \theta_2|} \notag \\[4mm]
\label{eq0rr3+}
\text{\bmm $\theta=\theta_1\rightarrow \theta_2, \theta_i\in \mi{Form}_{\mc L}, \theta_2\neq \gz$} \qquad & 
\dfrac{\tilde{p}_\mbbm{i}(\bar{x})\leftrightarrow (\theta_1\rightarrow \theta_2)}
      {\left\{\begin{array}{l}
              \tilde{p}_{\mbbm{i}_1}(\bar{x})\gleq \tilde{p}_{\mbbm{i}_2}(\bar{x})\vee \tilde{p}_{\mbbm{i}_1}(\bar{x})\swedge \tilde{p}_\mbbm{i}(\bar{x})\geql \tilde{p}_{\mbbm{i}_2}(\bar{x}), \\     
              \tilde{p}_{\mbbm{i}_2}(\bar{x})\gle \tilde{p}_{\mbbm{i}_1}(\bar{x})\vee \tilde{p}_\mbbm{i}(\bar{x})\geql \gu, \\                
              \tilde{p}_{\mbbm{i}_1}(\bar{x})\leftrightarrow \theta_1, \tilde{p}_{\mbbm{i}_2}(\bar{x})\leftrightarrow \theta_2
              \end{array}\right\}} \\[2mm]
\IEEEeqnarraymulticol{2}{l}{
|\text{Consequent}|=14+8\cdot |\bar{x}|+|\tilde{p}_{\mbbm{i}_1}(\bar{x})\leftrightarrow \theta_1|+|\tilde{p}_{\mbbm{i}_2}(\bar{x})\leftrightarrow \theta_2|<} \notag \\
\IEEEeqnarraymulticol{2}{l}{
\phantom{|\text{Consequent}|=\mbox{}}
                    25\cdot (1+|\bar{x}|)+|\tilde{p}_{\mbbm{i}_1}(\bar{x})\leftrightarrow \theta_1|+|\tilde{p}_{\mbbm{i}_2}(\bar{x})\leftrightarrow \theta_2|} \notag \\[4mm]
\label{eq0rr33+}
\text{\bmm $\theta=\theta_1\leftrightarrow \theta_2, \theta_i\in \mi{Form}_{\mc L}$} & 
\dfrac{\tilde{p}_\mbbm{i}(\bar{x})\leftrightarrow (\theta_1\leftrightarrow \theta_2)}
      {\left\{\begin{array}{l}
              \tilde{p}_{\mbbm{i}_1}(\bar{x})\gleq \tilde{p}_{\mbbm{i}_2}(\bar{x})\vee \tilde{p}_{\mbbm{i}_1}(\bar{x})\swedge \tilde{p}_\mbbm{i}(\bar{x})\geql \tilde{p}_{\mbbm{i}_2}(\bar{x}), \\
              \tilde{p}_{\mbbm{i}_2}(\bar{x})\gleq \tilde{p}_{\mbbm{i}_1}(\bar{x})\vee \tilde{p}_{\mbbm{i}_2}(\bar{x})\swedge \tilde{p}_\mbbm{i}(\bar{x})\geql \tilde{p}_{\mbbm{i}_1}(\bar{x}), \\
              \tilde{p}_{\mbbm{i}_1}(\bar{x})\gle \tilde{p}_{\mbbm{i}_2}(\bar{x})\vee \tilde{p}_{\mbbm{i}_2}(\bar{x})\gle \tilde{p}_{\mbbm{i}_1}(\bar{x})\vee \tilde{p}_\mbbm{i}(\bar{x})\geql \gu, \\ 
              \tilde{p}_{\mbbm{i}_1}(\bar{x})\leftrightarrow \theta_1, \tilde{p}_{\mbbm{i}_2}(\bar{x})\leftrightarrow \theta_2
              \end{array}\right\}} \\[2mm]
\IEEEeqnarraymulticol{2}{l}{
|\text{Consequent}|=25+15\cdot |\bar{x}|+|\tilde{p}_{\mbbm{i}_1}(\bar{x})\leftrightarrow \theta_1|+|\tilde{p}_{\mbbm{i}_2}(\bar{x})\leftrightarrow \theta_2|<} \notag \\
\IEEEeqnarraymulticol{2}{l}{
\phantom{|\text{Consequent}|=\mbox{}}
                    25\cdot (1+|\bar{x}|)+|\tilde{p}_{\mbbm{i}_1}(\bar{x})\leftrightarrow \theta_1|+|\tilde{p}_{\mbbm{i}_2}(\bar{x})\leftrightarrow \theta_2|} \notag \\[2mm]
\hline \hline \notag
\end{IEEEeqnarray}
\end{minipage}
\end{table}
\begin{table}
\caption{Binary interpolation rules for $\geql$, $\gleq$, and $\gle$}
\label{tab22}
\begin{minipage}[t]{\linewidth}
\footnotesize
\begin{IEEEeqnarray}{*LL}
\hline \hline \notag \\[1mm]
\notag 
\text{\bf Case} & \\[1mm]
\hline \notag \\[2mm]
\label{eq0rr7+}
\text{\bmm $\theta=\theta_1\geql \theta_2, \theta_i\in \mi{Form}_{\mc L}, \theta_2\neq \gz, \gu$} \qquad & 
\dfrac{\tilde{p}_\mbbm{i}(\bar{x})\leftrightarrow (\theta_1\geql \theta_2)}
      {\left\{\begin{array}{l}
              \tilde{p}_{\mbbm{i}_1}(\bar{x})\geql \tilde{p}_{\mbbm{i}_2}(\bar{x})\vee \tilde{p}_\mbbm{i}(\bar{x})\geql \gz, \\
              \tilde{p}_{\mbbm{i}_1}(\bar{x})\gle \tilde{p}_{\mbbm{i}_2}(\bar{x})\vee \tilde{p}_{\mbbm{i}_2}(\bar{x})\gle \tilde{p}_{\mbbm{i}_1}(\bar{x})\vee \tilde{p}_\mbbm{i}(\bar{x})\geql \gu, \\
              \tilde{p}_{\mbbm{i}_1}(\bar{x})\leftrightarrow \theta_1, \tilde{p}_{\mbbm{i}_2}(\bar{x})\leftrightarrow \theta_2
              \end{array}\right\}} \\[2mm]
\IEEEeqnarraymulticol{2}{l}{
|\text{Consequent}|=15+8\cdot |\bar{x}|+|\tilde{p}_{\mbbm{i}_1}(\bar{x})\leftrightarrow \theta_1|+|\tilde{p}_{\mbbm{i}_2}(\bar{x})\leftrightarrow \theta_2|<} \notag \\
\IEEEeqnarraymulticol{2}{l}{
\phantom{|\text{Consequent}|=\mbox{}}
                    25\cdot (1+|\bar{x}|)+|\tilde{p}_{\mbbm{i}_1}(\bar{x})\leftrightarrow \theta_1|+|\tilde{p}_{\mbbm{i}_2}(\bar{x})\leftrightarrow \theta_2|} \notag \\[4mm]
\label{eq0rr77+}
\text{\bmm $\theta=\theta_1\gleq \theta_2, \theta_i\in \mi{Form}_{\mc L}$} & 
\dfrac{\tilde{p}_\mbbm{i}(\bar{x})\leftrightarrow (\theta_1\gleq \theta_2)}
      {\left\{\begin{array}{l}
              \tilde{p}_{\mbbm{i}_1}(\bar{x})\gleq \tilde{p}_{\mbbm{i}_2}(\bar{x})\vee \tilde{p}_\mbbm{i}(\bar{x})\geql \gz, \\
              \tilde{p}_{\mbbm{i}_2}(\bar{x})\gle \tilde{p}_{\mbbm{i}_1}(\bar{x})\vee \tilde{p}_\mbbm{i}(\bar{x})\geql \gu, \\
              \tilde{p}_{\mbbm{i}_1}(\bar{x})\leftrightarrow \theta_1, \tilde{p}_{\mbbm{i}_2}(\bar{x})\leftrightarrow \theta_2
              \end{array}\right\}} \\[2mm]
\IEEEeqnarraymulticol{2}{l}{
|\text{Consequent}|=12+6\cdot |\bar{x}|+|\tilde{p}_{\mbbm{i}_1}(\bar{x})\leftrightarrow \theta_1|+|\tilde{p}_{\mbbm{i}_2}(\bar{x})\leftrightarrow \theta_2|<} \notag \\
\IEEEeqnarraymulticol{2}{l}{
\phantom{|\text{Consequent}|=\mbox{}}
                    25\cdot (1+|\bar{x}|)+|\tilde{p}_{\mbbm{i}_1}(\bar{x})\leftrightarrow \theta_1|+|\tilde{p}_{\mbbm{i}_2}(\bar{x})\leftrightarrow \theta_2|} \notag \\[4mm]
\label{eq0rr8+}
\text{\bmm $\begin{array}{l}
            \theta=\theta_1\gle \theta_2, \theta_i\in \mi{Form}_{\mc L}, \\ 
            \theta_1\neq \gz, \theta_2\neq \gu
            \end{array}$} & 
\dfrac{\tilde{p}_\mbbm{i}(\bar{x})\leftrightarrow (\theta_1\gle \theta_2)}
      {\left\{\begin{array}{l}
              \tilde{p}_{\mbbm{i}_1}(\bar{x})\gle \tilde{p}_{\mbbm{i}_2}(\bar{x})\vee \tilde{p}_\mbbm{i}(\bar{x})\geql \gz, \\
              \tilde{p}_{\mbbm{i}_2}(\bar{x})\gleq \tilde{p}_{\mbbm{i}_1}(\bar{x})\vee \tilde{p}_\mbbm{i}(\bar{x})\geql \gu, \\
              \tilde{p}_{\mbbm{i}_1}(\bar{x})\leftrightarrow \theta_1, \tilde{p}_{\mbbm{i}_2}(\bar{x})\leftrightarrow \theta_2
              \end{array}\right\}} \\[2mm]
\IEEEeqnarraymulticol{2}{l}{
|\text{Consequent}|=12+6\cdot |\bar{x}|+|\tilde{p}_{\mbbm{i}_1}(\bar{x})\leftrightarrow \theta_1|+|\tilde{p}_{\mbbm{i}_2}(\bar{x})\leftrightarrow \theta_2|<} \notag \\
\IEEEeqnarraymulticol{2}{l}{
\phantom{|\text{Consequent}|=\mbox{}}
                    25\cdot (1+|\bar{x}|)+|\tilde{p}_{\mbbm{i}_1}(\bar{x})\leftrightarrow \theta_1|+|\tilde{p}_{\mbbm{i}_2}(\bar{x})\leftrightarrow \theta_2|} \notag \\[2mm]
\hline \hline \notag
\end{IEEEeqnarray}
\end{minipage}
\end{table}
\begin{table}
\caption{Unary interpolation rules for $\rightarrow$, $\geql$, $\gle$, $\forall$, and $\exists$}
\label{tab3}
\begin{minipage}[t]{\linewidth}
\footnotesize
\begin{IEEEeqnarray}{*LL}
\hline \hline \notag \\[1mm]
\notag 
\text{\bf Case} & \\[1mm]
\hline \notag \\[2mm]
\label{eq0rr4+}
\text{\bmm $\theta=\theta_1\rightarrow \gz, \theta_1\in \mi{Form}_{\mc L}$} \qquad &
\dfrac{\tilde{p}_\mbbm{i}(\bar{x})\leftrightarrow (\theta_1\rightarrow \gz)}
      {\left\{\tilde{p}_{\mbbm{i}_1}(\bar{x})\geql \gz\vee \tilde{p}_\mbbm{i}(\bar{x})\geql \gz,
              \gz\gle \tilde{p}_{\mbbm{i}_1}(\bar{x})\vee \tilde{p}_\mbbm{i}(\bar{x})\geql \gu, 
              \tilde{p}_{\mbbm{i}_1}(\bar{x})\leftrightarrow \theta_1\right\}} \\[2mm]
\IEEEeqnarraymulticol{2}{l}{
|\text{Consequent}|=12+4\cdot |\bar{x}|+|\tilde{p}_{\mbbm{i}_1}(\bar{x})\leftrightarrow \theta_1|<25\cdot (1+|\bar{x}|)+|\tilde{p}_{\mbbm{i}_1}(\bar{x})\leftrightarrow \theta_1|} \notag \\[4mm]
\label{eq0rr777+}
\text{\bmm $\theta=\theta_1\geql \gz, \theta_1\in \mi{Form}_{\mc L}$} &
\dfrac{\tilde{p}_\mbbm{i}(\bar{x})\leftrightarrow (\theta_1\geql \gz)}
      {\left\{\tilde{p}_{\mbbm{i}_1}(\bar{x})\geql \gz\vee \tilde{p}_\mbbm{i}(\bar{x})\geql \gz, 
              \gz\gle \tilde{p}_{\mbbm{i}_1}(\bar{x})\vee \tilde{p}_\mbbm{i}(\bar{x})\geql \gu, 
              \tilde{p}_{\mbbm{i}_1}(\bar{x})\leftrightarrow \theta_1\right\}} \\[2mm]
\IEEEeqnarraymulticol{2}{l}{
|\text{Consequent}|=12+4\cdot |\bar{x}|+|\tilde{p}_{\mbbm{i}_1}(\bar{x})\leftrightarrow \theta_1|<25\cdot (1+|\bar{x}|)+|\tilde{p}_{\mbbm{i}_1}(\bar{x})\leftrightarrow \theta_1|} \notag \\[4mm]
\label{eq0rr7777+}
\text{\bmm $\theta=\theta_1\geql \gu, \theta_1\in \mi{Form}_{\mc L}$} &
\dfrac{\tilde{p}_\mbbm{i}(\bar{x})\leftrightarrow (\theta_1\geql \gu)}
      {\left\{\tilde{p}_{\mbbm{i}_1}(\bar{x})\geql \gu\vee \tilde{p}_\mbbm{i}(\bar{x})\geql \gz, 
              \tilde{p}_{\mbbm{i}_1}(\bar{x})\gle \gu\vee \tilde{p}_\mbbm{i}(\bar{x})\geql \gu, 
              \tilde{p}_{\mbbm{i}_1}(\bar{x})\leftrightarrow \theta_1\right\}} \\[2mm]
\IEEEeqnarraymulticol{2}{l}{
|\text{Consequent}|=12+4\cdot |\bar{x}|+|\tilde{p}_{\mbbm{i}_1}(\bar{x})\leftrightarrow \theta_1|<25\cdot (1+|\bar{x}|)+|\tilde{p}_{\mbbm{i}_1}(\bar{x})\leftrightarrow \theta_1|} \notag \\[4mm]
\label{eq0rr88+}
\text{\bmm $\theta=\gz\gle \theta_1, \theta_1\in \mi{Form}_{\mc L}$} &
\dfrac{\tilde{p}_\mbbm{i}(\bar{x})\leftrightarrow (\gz\gle \theta_1)}
      {\left\{\gz\gle \tilde{p}_{\mbbm{i}_1}(\bar{x})\vee \tilde{p}_\mbbm{i}(\bar{x})\geql \gz, 
              \tilde{p}_{\mbbm{i}_1}(\bar{x})\geql \gz\vee \tilde{p}_\mbbm{i}(\bar{x})\geql \gu,                              
              \tilde{p}_{\mbbm{i}_1}(\bar{x})\leftrightarrow \theta_1\right\}} \\[2mm]
\IEEEeqnarraymulticol{2}{l}{
|\text{Consequent}|=12+4\cdot |\bar{x}|+|\tilde{p}_{\mbbm{i}_1}(\bar{x})\leftrightarrow \theta_1|<25\cdot (1+|\bar{x}|)+|\tilde{p}_{\mbbm{i}_1}(\bar{x})\leftrightarrow \theta_1|} \notag \\[4mm]
\label{eq0rr888+}
\text{\bmm $\theta=\theta_1\gle \gu, \theta_1\in \mi{Form}_{\mc L}$} &
\dfrac{\tilde{p}_\mbbm{i}(\bar{x})\leftrightarrow (\theta_1\gle \gu)}
      {\left\{\tilde{p}_{\mbbm{i}_1}(\bar{x})\gle \gu\vee \tilde{p}_\mbbm{i}(\bar{x})\geql \gz, 
              \tilde{p}_{\mbbm{i}_1}(\bar{x})\geql \gu\vee \tilde{p}_\mbbm{i}(\bar{x})\geql \gu, 
              \tilde{p}_{\mbbm{i}_1}(\bar{x})\leftrightarrow \theta_1\right\}} \\[2mm]
\IEEEeqnarraymulticol{2}{l}{
|\text{Consequent}|=12+4\cdot |\bar{x}|+|\tilde{p}_{\mbbm{i}_1}(\bar{x})\leftrightarrow \theta_1|<25\cdot (1+|\bar{x}|)+|\tilde{p}_{\mbbm{i}_1}(\bar{x})\leftrightarrow \theta_1|} \notag \\[4mm]
\label{eq0rr5+}
\text{\bmm $\theta=\forall x\, \theta_1, \theta_1\in \mi{Form}_{\mc L}$} &
\dfrac{\tilde{p}_\mbbm{i}(\bar{x})\leftrightarrow \forall x\, \theta_1}
      {\left\{\tilde{p}_\mbbm{i}(\bar{x})\geql \forall x\, \tilde{p}_{\mbbm{i}_1}(\bar{x}),
              \tilde{p}_{\mbbm{i}_1}(\bar{x})\leftrightarrow \theta_1\right\}} \\[2mm]
\IEEEeqnarraymulticol{2}{l}{
|\text{Consequent}|=5+2\cdot |\bar{x}|+|\tilde{p}_{\mbbm{i}_1}(\bar{x})\leftrightarrow \theta_1|<25\cdot (1+|\bar{x}|)+|\tilde{p}_{\mbbm{i}_1}(\bar{x})\leftrightarrow \theta_1|} \notag \\[4mm]
\label{eq0rr6+}
\text{\bmm $\theta=\exists x\, \theta_1, \theta_1\in \mi{Form}_{\mc L}$} &
\dfrac{\tilde{p}_\mbbm{i}(\bar{x})\leftrightarrow \exists x\, \theta_1}
      {\left\{\tilde{p}_\mbbm{i}(\bar{x})\geql \exists x\, \tilde{p}_{\mbbm{i}_1}(\bar{x}),
              \tilde{p}_{\mbbm{i}_1}(\bar{x})\leftrightarrow \theta_1\right\}} \\[2mm]
\IEEEeqnarraymulticol{2}{l}{
|\text{Consequent}|=5+2\cdot |\bar{x}|+|\tilde{p}_{\mbbm{i}_1}(\bar{x})\leftrightarrow \theta_1|<25\cdot (1+|\bar{x}|)+|\tilde{p}_{\mbbm{i}_1}(\bar{x})\leftrightarrow \theta_1|} \notag \\[2mm]
\hline \hline \notag
\end{IEEEeqnarray}
\end{minipage}
\end{table}
\qed
\end{proof}

\begin{lemma}
\label{le1}
Let $n_\phi\in \mbb{N}$ and $\phi\in \mi{Form}_{\mc L}$.
There exist either $J_\phi=\emptyset$, or $n_{J_\phi}$, $J_\phi=\{(n_\phi,j) \,|\, j\leq n_{J_\phi}\}$,
$J_\phi\subseteq_{\mc F} \{(n_\phi,j) \,|\, j\in \mbb{N}\}\subseteq \mbb{I}$, 
$S_\phi\subseteq_{\mc F} \mi{OrdCl}_{{\mc L}\cup \{\tilde{p}_\mbbm{j} \,|\, \mbbm{j}\in J_\phi\}}$ such that
\begin{enumerate}[\rm (a)]
\item
$\mi{card}(J_\phi)\leq 2\cdot |\phi|$; 
\item
either $J_\phi=\emptyset$, $S_\phi=\{\square\}$, or $J_\phi=S_\phi=\emptyset$, or $J_\phi\neq \emptyset$, $\square\not\in S_\phi\neq \emptyset$; 
\item
there exists an interpretation ${\mf A}$ of ${\mc L}$ satisfying ${\mf A}\models \phi$ if and only if 
there exists an interpretation ${\mf A}'$ of ${\mc L}\cup \{\tilde{p}_\mbbm{j} \,|\, \mbbm{j}\in J_\phi\}$ satisfying ${\mf A}'\models S_\phi$; 
${\mf A}={\mf A}'|_{\mc L}$;
\item
$|S_\phi|\in O(|\phi|^2)$,
the number of all elementary operations of the translation of $\phi$ to $S_\phi$ is in $O(|\phi|^2)$;
the time complexity of the translation of $\phi$ to $S_\phi$ is in $O(|\phi|^2\cdot (\log (1+n_\phi)+\log |\phi|))$;
\item
if $S_\phi\neq \emptyset, \{\square\}$, then $J_\phi\neq \emptyset$;
for all $C\in S_\phi$, $\emptyset\neq \mi{preds}(C)\cap \tilde{\mbb{P}}\subseteq \{\tilde{p}_\mbbm{j} \,|\, \mbbm{j}\in J_\phi\}$;
\item
$\mi{tcons}(S_\phi)-\{\gz,\gu\}\subseteq \mi{tcons}(\phi)-\{\gz,\gu\}$.
\end{enumerate}
\end{lemma}

\begin{proof}
A straightforward consequence of Lemmata \ref{le111} and \ref{le11}, cf. Appendix, Subsection \ref{S7.2a}.
\qed
\end{proof}

\begin{corollary}
\label{cor12}
Let $n_0\in \mbb{N}$ and $T\subseteq \mi{Form}_{\mc L}$.
There exist $J_T\subseteq \{(i,j) \,|\, i\geq n_0, j\in \mbb{N}\}\subseteq \mbb{I}$ and 
$S_T\subseteq \mi{OrdCl}_{{\mc L}\cup \{\tilde{p}_\mbbm{j} \,|\, \mbbm{j}\in J_T\}}$ such that
\begin{enumerate}[\rm (a)]
\item
either $J_T=\emptyset$, $S_T=\{\square\}$, or $J_T=S_T=\emptyset$, or $J_T\neq \emptyset$, $\square\not\in S_T\neq \emptyset$; 
\item
there exists an interpretation ${\mf A}$ of ${\mc L}$ satisfying ${\mf A}\models T$ if and only if 
there exists an interpretation ${\mf A}'$ of ${\mc L}\cup \{\tilde{p}_\mbbm{j} \,|\, \mbbm{j}\in J_T\}$ satisfying ${\mf A}'\models S_T$; 
${\mf A}={\mf A}'|_{\mc L}$;
\item
if $T\subseteq_{\mc F} \mi{Form}_{\mc L}$, then $J_T\subseteq_{\mc F} \{(i,j) \,|\, i\geq n_0, j\in \mbb{N}\}\subseteq \mbb{I}$, $\mi{card}(J_T)\leq 2\cdot |T|$, 
$S_T\subseteq_{\mc F} \mi{OrdCl}_{{\mc L}\cup \{\tilde{p}_\mbbm{j} \,|\, \mbbm{j}\in J_T\}}$, $|S_T|\in O(|T|^2)$, 
the number of all elementary operations of the translation of $T$ to $S_T$ is in $O(|T|^2)$;
the time complexity of the translation of $T$ to $S_T$ is in $O(|T|^2\cdot \log (1+n_0+|T|))$; 
\item
if $S_T\neq \emptyset, \{\square\}$, then $J_T\neq \emptyset$;
for all $C\in S_T$, $\emptyset\neq \mi{preds}(C)\cap \tilde{\mbb{P}}\subseteq \{\tilde{p}_\mbbm{j} \,|\, \mbbm{j}\in J_T\}$;
\item
$\mi{tcons}(S_T)-\{\gz,\gu\}\subseteq \mi{tcons}(T)-\{\gz,\gu\}$.
\end{enumerate}
\end{corollary}

\begin{proof}
A straightforward consequence of Lemma \ref{le1}, cf. Appendix, Subsection \ref{S7.3}.
\qed
\end{proof}

\begin{theorem}
\label{T1}
Let $n_0\in \mbb{N}$, $\phi\in \mi{Form}_{\mc L}$, $T\subseteq \mi{Form}_{\mc L}$.
There exist $J_T^\phi\subseteq \{(i,j) \,|\, i\geq n_0, j\in \mbb{N}\}\subseteq \mbb{I}$ and
$S_T^\phi\subseteq \mi{OrdCl}_{{\mc L}\cup \{\tilde{p}_\mbbm{j} \,|\, \mbbm{j}\in J_T^\phi\}}$ such that
\begin{enumerate}[\rm (i)]
\item
there exists an interpretation ${\mf A}$ of ${\mc L}$ satisfying ${\mf A}\models T$ and ${\mf A}\not\models \phi$ if and only if 
there exists an interpretation ${\mf A}'$ for ${\mc L}\cup \{\tilde{p}_\mbbm{j} \,|\, \mbbm{j}\in J_T^\phi\}$ satisfying ${\mf A}'\models S_T^\phi$; 
${\mf A}={\mf A}'|_{\mc L}$; 
\item
$T\models \phi$ if and only if $S_T^\phi$ is unsatisfiable;
\item
if $T\subseteq_{\mc F} \mi{Form}_{\mc L}$, then $J_T^\phi\subseteq_{\mc F} \{(i,j) \,|\, i\geq n_0, j\in \mbb{N}\}\subseteq \mbb{I}$, $\mi{card}(J_T^\phi)\in O(|\phi|+|T|)$,
$S_T^\phi\subseteq_{\mc F} \mi{OrdCl}_{{\mc L}\cup \{\tilde{p}_\mbbm{j} \,|\, \mbbm{j}\in J_T^\phi\}}$, $|S_T^\phi|\in O(|\phi|^2+|T|^2)$,
the number of all elementary operations of the translation of $\phi$ and $T$ to $S_T^\phi$ is in $O(|\phi|^2+|T|^2)$;
the time complexity of the translation of $\phi$ and $T$ to $S_T^\phi$ is in $O(|\phi|^2\cdot (\log (1+n_0)+\log |\phi|)+|T|^2\cdot \log (1+n_0+|T|))$;
\item
$\mi{tcons}(S_T^\phi)-\{\gz,\gu\}\subseteq (\mi{tcons}(\phi)\cup \mi{tcons}(T))-\{\gz,\gu\}$.
\end{enumerate}
\end{theorem}

\begin{proof}
A straightforward consequence of Lemmata \ref{le111}, \ref{le11}, and Corollary \ref{cor12}, cf. Appendix, Subsection \ref{S7.4a}.
\qed
\end{proof}

For illustration purposes, we translate $\phi=\forall x\, (\gz\gle a(x))\wedge \exists y\, (\gz\gle b(y))\leftrightarrow \exists z\, (\gz\gle a(z)\swedge b(z))\in \mi{Form}_{\mc L}$ to clausal form
using the binary and unary interpolation rules, Tables \ref{tab2}--\ref{tab3}.
During translation, we shall introduce fresh predicate symbols of the form $\tilde{p}_\mbbm{i}$, $\mbbm{i}\in \mbb{I}$ (for simplicity of this example, $\mbbm{i}\in \mbb{N}$).
Auxiliary atoms with fresh predicate symbols will correspond to respective subformulae of $\phi$.
The input formula $\phi$ contains the variables $x$, $y$, and $z$; therefore, auxiliary atoms will be of the form $\tilde{p}_\mbbm{i}(x,y,z)$.
The initial theory of the translation reads as follows:
\begin{IEEEeqnarray*}{LL}
\Big\{\tilde{p}_0(x,y,z)\geql \gu,
& \\
\phantom{\Big\{}
      \tilde{p}_0(x,y,z)\leftrightarrow \big(\underbrace{\forall x\, (\gz\gle a(x))\wedge \exists y\, (\gz\gle b(y))}_{\tilde{p}_1}\rightarrow 
                                             \underbrace{\exists z\, (\gz\gle a(z)\swedge b(z))}_{\tilde{p}_2}\big)\Big\}. \quad
& (\ref{eq0rr3+}) 
\end{IEEEeqnarray*}
We have introduced an auxiliary atom $\tilde{p}_0(x,y,z)$ corresponding to the entire formula $\phi$.
$\tilde{p}_0(x,y,z)$ is set to equal $\gu$, which causes a positive start of the translation.
The resulting order clausal theory will be equisatisfiable to $\phi$.
The correspondence between $\tilde{p}_0(x,y,z)$ and $\phi$ is expressed by the second equivalence.
The main connective of $\phi$ is an implication.
So, we apply the binary interpolation rule (\ref{eq0rr3+}) for implication from Table \ref{tab2}.
We introduce auxiliary atoms $\tilde{p}_1(x,y,z)$ and $\tilde{p}_2(x,y,z)$ for the respective subformulae 
$\forall x\, (\gz\gle a(x))\wedge \exists y\, (\gz\gle b(y))$ and $\exists z\, (\gz\gle a(z)\swedge b(z))$, and rewrite the initial theory as follows:
\begin{IEEEeqnarray*}{LL}
\Big\{\tilde{p}_0(x,y,z)\geql \gu,
& \\
\phantom{\Big\{}
      \tilde{p}_1(x,y,z)\gleq \tilde{p}_2(x,y,z)\vee \tilde{p}_1(x,y,z)\swedge \tilde{p}_0(x,y,z)\geql \tilde{p}_2(x,y,z), \quad
& \\
\phantom{\Big\{}
      \tilde{p}_2(x,y,z)\gle \tilde{p}_1(x,y,z)\vee \tilde{p}_0(x,y,z)\geql \gu, 
& \\
\phantom{\Big\{}
      \tilde{p}_1(x,y,z)\leftrightarrow \underbrace{\forall x\, (\gz\gle a(x))}_{\tilde{p}_3}\wedge \underbrace{\exists y\, (\gz\gle b(y))}_{\tilde{p}_4},
& \\
\phantom{\Big\{}
      \tilde{p}_2(x,y,z)\leftrightarrow \exists z\, (\underbrace{\gz\gle a(z)\swedge b(z)}_{\tilde{p}_5})\Big\}. 
& (\ref{eq0rr1+})\ (\ref{eq0rr6+}) 
\end{IEEEeqnarray*}
We have got two recursive subcases for the subformulae $\forall x\, (\gz\gle a(x))\wedge \exists y\, (\gz\gle b(y))$ and $\exists z\, (\gz\gle a(z)\swedge b(z))$ (the last two equivalences).
The respective subcases can be solved by the binary interpolation rule (\ref{eq0rr1+}) for $\wedge$, Table \ref{tab2}, and by the unary interpolation rule (\ref{eq0rr6+}) for $\exists$, Table \ref{tab3}.
We introduce auxiliary atoms $\tilde{p}_3(x,y,z)$ and $\tilde{p}_4(x,y,z)$ (in the first subcase) and $\tilde{p}_5(x,y,z)$ (in the second subcase).
We obtain next intermediate theory:
\begin{IEEEeqnarray*}{LL}
\Big\{\tilde{p}_0(x,y,z)\geql \gu,
& \\
\phantom{\Big\{}
      \tilde{p}_1(x,y,z)\gleq \tilde{p}_2(x,y,z)\vee \tilde{p}_1(x,y,z)\swedge \tilde{p}_0(x,y,z)\geql \tilde{p}_2(x,y,z), \quad
& \\
\phantom{\Big\{}
      \tilde{p}_2(x,y,z)\gle \tilde{p}_1(x,y,z)\vee \tilde{p}_0(x,y,z)\geql \gu, 
& \\
\phantom{\Big\{}
      \tilde{p}_3(x,y,z)\gleq \tilde{p}_4(x,y,z)\vee \tilde{p}_1(x,y,z)\geql \tilde{p}_4(x,y,z), 
& \\
\phantom{\Big\{}
      \tilde{p}_4(x,y,z)\gle \tilde{p}_3(x,y,z)\vee \tilde{p}_1(x,y,z)\geql \tilde{p}_3(x,y,z),
& \\
\phantom{\Big\{}
      \tilde{p}_3(x,y,z)\leftrightarrow \forall x\, (\underbrace{\gz\gle a(x)}_{\tilde{p}_6}),
      \tilde{p}_4(x,y,z)\leftrightarrow \exists y\, (\underbrace{\gz\gle b(y)}_{\tilde{p}_7}),
& \\
\phantom{\Big\{}
      \tilde{p}_2(x,y,z)\geql \exists z\, \tilde{p}_5(x,y,z),
      \tilde{p}_5(x,y,z)\leftrightarrow \gz\gle \underbrace{a(z)\swedge b(z)}_{\tilde{p}_8}\Big\}. 
& (\ref{eq0rr5+})\ (\ref{eq0rr6+})\ (\ref{eq0rr88+})
\end{IEEEeqnarray*}
We have got three recursive subcases for the subformulae $\forall x\, (\gz\gle a(x))$, $\exists y\, (\gz\gle b(y))$, and $\gz\gle a(z)\swedge b(z)$.
The respective subcases can be solved by the unary interpolation rules (\ref{eq0rr5+}) for $\forall$, (\ref{eq0rr6+}) for $\exists$, and (\ref{eq0rr88+}) for $\gz\gle$, Table \ref{tab3}.
We introduce auxiliary atoms $\tilde{p}_6(x,y,z)$ (in the first subcase), $\tilde{p}_7(x,y,z)$ (in the second subcase), and $\tilde{p}_8(x,y,z)$ (in the third subcase).
We get another intermediate theory:
\begin{IEEEeqnarray*}{LL}
\Big\{\tilde{p}_0(x,y,z)\geql \gu,
& \\
\phantom{\Big\{}
      \tilde{p}_1(x,y,z)\gleq \tilde{p}_2(x,y,z)\vee \tilde{p}_1(x,y,z)\swedge \tilde{p}_0(x,y,z)\geql \tilde{p}_2(x,y,z), 
& \\
\phantom{\Big\{}
      \tilde{p}_2(x,y,z)\gle \tilde{p}_1(x,y,z)\vee \tilde{p}_0(x,y,z)\geql \gu, 
& \\
\phantom{\Big\{}
      \tilde{p}_3(x,y,z)\gleq \tilde{p}_4(x,y,z)\vee \tilde{p}_1(x,y,z)\geql \tilde{p}_4(x,y,z),
& \\
\phantom{\Big\{}
      \tilde{p}_4(x,y,z)\gle \tilde{p}_3(x,y,z)\vee \tilde{p}_1(x,y,z)\geql \tilde{p}_3(x,y,z),
& \\
\phantom{\Big\{}
      \tilde{p}_3(x,y,z)\geql \forall x\, \tilde{p}_6(x,y,z),
      \tilde{p}_6(x,y,z)\leftrightarrow \gz\gle \underbrace{a(x)}_{\tilde{p}_9},
& \\
\phantom{\Big\{}
      \tilde{p}_4(x,y,z)\geql \exists y\, \tilde{p}_7(x,y,z),
      \tilde{p}_7(x,y,z)\leftrightarrow \gz\gle \underbrace{b(y)}_{\tilde{p}_{10}},
& \\
\phantom{\Big\{}
      \tilde{p}_2(x,y,z)\geql \exists z\, \tilde{p}_5(x,y,z),
& \\
\phantom{\Big\{}      
      \gz\gle \tilde{p}_8(x,y,z)\vee \tilde{p}_5(x,y,z)\geql \gz,
      \tilde{p}_8(x,y,z)\geql \gz\vee \tilde{p}_5(x,y,z)\geql \gu, \quad
& \\
\phantom{\Big\{}
      \tilde{p}_8(x,y,z)\leftrightarrow \underbrace{a(z)}_{\tilde{p}_{11}}\swedge \underbrace{b(z)}_{\tilde{p}_{12}}\Big\}.
& (\ref{eq0rr88+})\ (\ref{eq0rr88+})\ (\ref{eq0rr11+})
\end{IEEEeqnarray*}
We have again got three recursive subcases for the subformulae $\gz\gle a(x)$, $\gz\gle b(y)$, and $a(z)\swedge b(z)$.
The respective subcases can be solved by the unary interpolation rule (\ref{eq0rr88+}) for $\gz\gle$, Table \ref{tab3}, and by the binary interpolation rule (\ref{eq0rr11+}) for $\swedge$, Table \ref{tab2}.
We introduce four auxiliary atoms $\tilde{p}_9(x,y,z)$ (in the first subcase), $\tilde{p}_{10}(x,y,z)$ (in the second subcase), and $\tilde{p}_{11}(x,y,z)$, $\tilde{p}_{12}(x,y,z)$ (in the third subcase).
In all the subcases, we have reached the atomic level: $a(x)$, $b(y)$, $a(z)$, and $b(z)$ are atoms; 
therefore, we put $\tilde{p}_9(x,y,z)\geql a(x)$, $\tilde{p}_{10}(x,y,z)\geql b(y)$, $\tilde{p}_{11}(x,y,z)\geql a(z)$, and $\tilde{p}_{12}(x,y,z)\geql b(z)$.
The resulting order clausal theory $S^\phi$ is of the form
\begin{IEEEeqnarray*}{LL}
S^\phi=\Big\{\tilde{p}_0(x,y,z)\geql \gu,
& \\
\phantom{S^\phi=\Big\{}
             \tilde{p}_1(x,y,z)\gleq \tilde{p}_2(x,y,z)\vee \tilde{p}_1(x,y,z)\swedge \tilde{p}_0(x,y,z)\geql \tilde{p}_2(x,y,z),
& \\
\phantom{S^\phi=\Big\{}
             \tilde{p}_2(x,y,z)\gle \tilde{p}_1(x,y,z)\vee \tilde{p}_0(x,y,z)\geql \gu, 
& \\
\phantom{S^\phi=\Big\{}
             \tilde{p}_3(x,y,z)\gleq \tilde{p}_4(x,y,z)\vee \tilde{p}_1(x,y,z)\geql \tilde{p}_4(x,y,z),
& \\
\phantom{S^\phi=\Big\{}
             \tilde{p}_4(x,y,z)\gle \tilde{p}_3(x,y,z)\vee \tilde{p}_1(x,y,z)\geql \tilde{p}_3(x,y,z),
& \\
\phantom{S^\phi=\Big\{}
             \tilde{p}_3(x,y,z)\geql \forall x\, \tilde{p}_6(x,y,z),
& \\
\phantom{S^\phi=\Big\{}
             \gz\gle \tilde{p}_9(x,y,z)\vee \tilde{p}_6(x,y,z)\geql \gz,
             \tilde{p}_9(x,y,z)\geql \gz\vee \tilde{p}_6(x,y,z)\geql \gu,
& \\
\phantom{S^\phi=\Big\{}
             \tilde{p}_9(x,y,z)\geql a(x),
& \\
\phantom{S^\phi=\Big\{}
             \tilde{p}_4(x,y,z)\geql \exists y\, \tilde{p}_7(x,y,z),
& \\
\phantom{S^\phi=\Big\{}
             \gz\gle \tilde{p}_{10}(x,y,z)\vee \tilde{p}_7(x,y,z)\geql \gz,
             \tilde{p}_{10}(x,y,z)\geql \gz\vee \tilde{p}_7(x,y,z)\geql \gu,
& \\
\phantom{S^\phi=\Big\{}
             \tilde{p}_{10}(x,y,z)\geql b(y),
& \\
\phantom{S^\phi=\Big\{}
             \tilde{p}_2(x,y,z)\geql \exists z\, \tilde{p}_5(x,y,z),
& \\
\phantom{S^\phi=\Big\{}
             \gz\gle \tilde{p}_8(x,y,z)\vee \tilde{p}_5(x,y,z)\geql \gz,
             \tilde{p}_8(x,y,z)\geql \gz\vee \tilde{p}_5(x,y,z)\geql \gu,
& \\
\phantom{S^\phi=\Big\{}
             \tilde{p}_8(x,y,z)\geql \tilde{p}_{11}(x,y,z)\swedge \tilde{p}_{12}(x,y,z),
             \tilde{p}_{11}(x,y,z)\geql a(z),      
             \tilde{p}_{12}(x,y,z)\geql b(z)\Big\}.
\end{IEEEeqnarray*}
By Lemma \ref{le1}(c), $\phi$ is equisatisfiable to $S^\phi\subseteq \mi{OrdCl}_{{\mc L}\cup \{\tilde{p}_0,\dots,\tilde{p}_{12}\}}$.
During the translation, we have introduced the fresh atoms $\tilde{p}_0(x,y,z),\dots,\tilde{p}_{12}(x,y,z)$.

\section{Hyperresolution over order clauses}
\label{S4}

In this section, we propose an order hyperresolution calculus operating over order clausal theories, and prove its refutational soundness and completeness.
The calculus works with closed order clauses: closed instances of the input order clausal theory, order clauses comparing truth constants, and order clauses derived by the rules.
Its key notion is that of contradiction of a set of order literals.
In G\"{o}del logic \cite{Guller2019b}, a contradiction is a chain of order literals where neighbouring order literals share a common element.
In Product logic, chaining is replaced with multiplication: order literals can be raised to positive rational powers and multiplied component-wise, 
and a set of order literals is contradictory if some product of their powers is a contradiction, e.g. of the form $\Cn\gle \Cn$.
Since we cannot cancel by zero, the elements of such order literals have to be guarded, i.e. we have to know that they are greater than $\gz$.

The section is organised as follows.
We begin with the algebra of literals: contradictions, tautologies, products, and powers.
In Subsection \ref{S4.1}, we introduce the order hyperresolution rules and the notion of deduction.
In Subsection \ref{S4.2}, we prove the refutational soundness and completeness of the calculus, and solve the deduction problem.
In Subsection \ref{S4.3}, we give an example of refutation.

At first, we introduce some basic notions and notation.
Let $\Cn, \Cn_1, \Cn_2\in \mi{Conj}_{\mc L}$, $\varepsilon\in \{\gz,\gu\}\cup \mi{Conj}_{\mc L}$, $l\in \mi{OrdLit}_{\mc L}$, $C\in \mi{OrdCl}_{\mc L}$.
$l$ is a contradiction iff either $l=\gz\geql \gu$, or $l=\gu\gleq \gz$, or $l=\varepsilon\gle \gz$, or $l=\gu\gle \varepsilon$, or $l=\Cn_1\gle \Cn_2$, $\Cn_1\sqsubseteq \Cn_2$.
$l$ is a tautology iff either $l=\varepsilon\geql \varepsilon$, or $l=\gz\gleq \varepsilon$, or $l=\varepsilon\gleq \gu$, or $l=\Cn_1\gleq \Cn_2$, $\Cn_2\sqsubseteq \Cn_1$, or $l=\gz\gle \gu$.
$\langle l\rangle\in \mi{Lit}_{\mc L}$ is a contradiction (tautology) iff $l$ is a contradiction (tautology).
Let $l, l_1, l_2\in \mi{Lit}_{\mc L}$.
We define an auxiliary binary operator $\mult : (\{\gz,\gu\}\cup \mi{Conj}_{\mc L})\times (\{\gz,\gu\}\cup \mi{Conj}_{\mc L})\longrightarrow \{\gz,\gu\}\cup \mi{Conj}_{\mc L}$ as follows:
\begin{alignat*}{1}
\gz\mult \varepsilon=\varepsilon\mult \gz &= \gz; \\
\gu\mult \varepsilon=\varepsilon\mult \gu &= \varepsilon; \\[1mm]
\Cn_1\mult \Cn_2                          &= \{a^{r_1+r_2} \,|\, a^{r_1}\in \Cn_1, a^{r_2}\in \Cn_2, a\in \mi{Atom}_{\mc L}\cup \overline{C}_{\mc L}\cup \mi{QAtom}_{\mc L}, \\
                                          &\phantom{\mbox{}=\{a^{r_1+r_2} \,|\, \mbox{}}
                                                                 r_1, r_2\in \mbb{Q}^+\}\cup \\
                                          &\phantom{\mbox{}=\mbox{}}
                                             \{a^{r_1} \,|\, a^{r_1}\in \Cn_1, a\in \mi{Atom}_{\mc L}\cup \overline{C}_{\mc L}\cup \mi{QAtom}_{\mc L}, r_1\in \mbb{Q}^+, \\
                                          &\phantom{\mbox{}=\{a^{r_1} \,|\, \mbox{}}
                                                             a\not\in \mi{atoms}(\Cn_2)\cup \mi{tcons}(\Cn_2)\cup \mi{qatoms}(\Cn_2)\}\cup \\
                                          &\phantom{\mbox{}=\mbox{}}
                                             \{a^{r_2} \,|\, a^{r_2}\in \Cn_2, a\in \mi{Atom}_{\mc L}\cup \overline{C}_{\mc L}\cup \mi{QAtom}_{\mc L}, r_2\in \mbb{Q}^+, \\
                                          &\phantom{\mbox{}=\{a^{r_2} \,|\, \mbox{}}
                                                             a\not\in \mi{atoms}(\Cn_1)\cup \mi{tcons}(\Cn_1)\cup \mi{qatoms}(\Cn_1)\}.
\end{alignat*}                          
The operator $\mult$ returns the product of two input expressions (truth constants or conjunctions of powers).
Note that $\mult$ is commutative and associative.
Let $s\in \mbb{Q}_0^+$.
We define an $s$th power of $\varepsilon$ as follows:
\begin{alignat*}{1}
\gz^0=\gu^0=\Cn^0 &= \gu; \\
\gz^s             &= \gz\ \text{\it if}\ s\in \mbb{Q}^+; \\
\gu^s             &= \gu\ \text{\it if}\ s\in \mbb{Q}^+; \\
\Cn^s             &= \{a^{r\cdot s} \,|\, a^r\in \Cn, a\in \mi{Atom}_{\mc L}\cup \overline{C}_{\mc L}\cup \mi{QAtom}_{\mc L}, r\in \mbb{Q}^+\}\ \text{\it if}\ s\in \mbb{Q}^+; \\
                  &\in \{\gz,\gu\}\cup \mi{Conj}_{\mc L}.
\end{alignat*}                          
Note that if $s\in \mbb{Q}^+$, then $\emptyset\neq \Cn, \Cn^s\subseteq_{\mc F} \mi{Pow}_{\mc L}$; 
for all $a_1^{r_1}, a_2^{r_2}\in \Cn^s$, $a_i\in \mi{Atom}_{\mc L}\cup \overline{C}_{\mc L}\cup \mi{QAtom}_{\mc L}$, $r_i\in \mbb{Q}^+$, satisfying $a_1^{r_1}\neq a_2^{r_2}$, 
there exist $r_1^*, r_2^*\in \mbb{Q}^+$ satisfying $r_1=r_1^*\cdot s$, $r_2=r_2^*\cdot s$, $a_1^{r_1^*}, a_2^{r_2^*}\in \Cn$, $a_1^{r_1^*}\neq a_2^{r_2^*}$, $a_1\neq a_2$;
$\Cn^s\in \mi{Conj}_{\mc L}$.
The operator $\mult$ can be extended to literals component-wise.
$\mult : (\{\gz,\gu\}\cup \mi{Lit}_{\mc L})\times (\{\gz,\gu\}\cup \mi{Lit}_{\mc L})\longrightarrow \{\gz,\gu\}\cup \mi{Lit}_{\mc L}$ is defined as follows:
\begin{alignat*}{1}
\gz\mult \mu=\mu\mult \gz &= \gz; \\
\gu\mult \mu=\mu\mult \gu &= \mu; \\[1mm]
l_1\mult l_2              &= (\varepsilon_1^1\mult \varepsilon_1^2)\diamond (\varepsilon_2^1\mult \varepsilon_2^2)\ 
                             \text{\it if}\ l_i=\varepsilon_1^i\diamond^i \varepsilon_2^i, \varepsilon_j^i\in \{\gz,\gu\}\cup \mi{Conj}_{\mc L}, \diamond^i\in \{\geql,\gleq,\gle\}, \\[1mm]
                          &\phantom{\mbox{}=\mbox{}}
                             \diamond=\left\{\begin{array}{ll}
                                             \geql &\ \text{\it if}\ \diamond^1=\diamond^2=\geql, \\[1mm]
                                             \gleq &\ \text{\it if either}\ \diamond^1=\geql, \diamond^2=\gleq,\
                                                      \text{\it or}\ \diamond^1=\gleq, \diamond^2=\geql,\
                                                      \text{\it or}\ \diamond^1=\diamond^2=\gleq, \\[1mm]
                                             \gle  &\ \text{\it if}\ \diamond^1=\gle\ \text{\it or}\ \diamond^2=\gle.
                                             \end{array}
                                      \right.
\end{alignat*}
Note that $\mult$ is still commutative and associative.
We define an $s$th power of $l$ as follows:
\begin{alignat*}{1}
l^0 &= \gu; \\
l^s &= \varepsilon_1^s\diamond \varepsilon_2^s\ \text{\it if}\ s\in \mbb{Q}^+, l=\varepsilon_1\diamond \varepsilon_2, \varepsilon_i\in \{\gz,\gu\}\cup \mi{Conj}_{\mc L}, 
                                                                               \diamond\in \{\geql,\gleq,\gle\}; \\
    &\in \{\gu\}\cup \mi{Lit}_{\mc L}.
\end{alignat*}
Let $I\subseteq_{\mc F} \mbb{N}$, $l_i\in \mi{Lit}_{\mc L}$, $s_i\in \mbb{Q}_0^+$, $i\in I$.
We define the product $\bigmult_{i\in I} l_i^{s_i}$ of powers of literals $l_i^{s_i}$, $i\in I$, by recursion on $I$ as follows:
\begin{alignat*}{1}
\bigmult_{i\in I} l_i^{s_i} &= \left\{\begin{array}{ll}
                                      \gu                                                        &\ \text{\it if}\ I=\emptyset, \\[1mm]   
                                      l_{i^*}^{s_{i^*}}\mult \bigmult_{i\in I-\{i^*\}} l_i^{s_i} &\ \text{\it if there exists}\ i^*\in I;
                                      \end{array}
                               \right. \\[1mm]
                            &\in \{\gu\}\cup \mi{Lit}_{\mc L}.
\end{alignat*}
$a\geql \gz\vee \gz\gle a\in \mi{OrdCl}_{\mc L}$ is called a $\gz$-dichotomy of ${\mc L}$.
$\Cn_1\gleq \Cn_2\vee \Cn_2\gle \Cn_1\in \mi{PurOrdCl}_{\mc L}$, $\Cn_1\neq \Cn_2$, is called a pure dichotomy of ${\mc L}$.
Let ${\mc L}^\#$ be a first-order language.
Let $A\subseteq \mi{GAtom}_{{\mc L}^\#}\cup \{\gz,\gu\}\cup \overline{C}_{\mc L}\cup \mi{GQAtom}_{{\mc L}^\#}$.
We denote
\begin{alignat*}{1}
\mi{GPow}_A^{{\mc L}^\#}    &= \{p \,|\, p\in \mi{GPow}_{{\mc L}^\#}, \mi{atoms}(p)\cup \mi{tcons}(p)\cup \mi{qatoms}(p)\subseteq A\}, \\
\mi{GConj}_A^{{\mc L}^\#}   &= \{\Cn \,|\, \Cn\in \mi{GConj}_{{\mc L}^\#}, \Cn\subseteq \mi{GPow}_A^{{\mc L}^\#}\}, \\
\mi{GLit}_A^{{\mc L}^\#}    &= \{\varepsilon_1\diamond \varepsilon_2 \,|\, \varepsilon_1\diamond \varepsilon_2\in \mi{GLit}_{{\mc L}^\#},
                                                                           \varepsilon_i\in (\{\gz,\gu\}\cap A)\cup \mi{GConj}_A^{{\mc L}^\#}, \diamond\in \{\geql,\gleq,\gle\}\}, \\[1mm]
\mi{GOrdLit}_A^{{\mc L}^\#} &= \{\varepsilon_1\diamond \varepsilon_2 \,|\, \varepsilon_1\diamond \varepsilon_2\in \mi{GOrdLit}_{{\mc L}^\#},
                                                                           \varepsilon_i\in (\{\gz,\gu\}\cap A)\cup \mi{GConj}_A^{{\mc L}^\#}, \\
                            &\phantom{\mbox{}=\{\varepsilon_1\diamond \varepsilon_2 \,|\, \mbox{}}
                                                                           \diamond\in \{\geql,\gleq,\gle\}\}, \\[1mm]
\mi{GOrdCl}_A^{{\mc L}^\#}  &= \{C \,|\, C\in \mi{GOrdCl}_{{\mc L}^\#}, C\subseteq \mi{GOrdLit}_A^{{\mc L}^\#}\}.
\end{alignat*}
Let $p\in \mi{GPow}_{{\mc L}^\#}$ ($\Cn\in \mi{GConj}_{{\mc L}^\#}$, $\varepsilon_1\diamond \varepsilon_2\in \mi{GLit}_{{\mc L}^\#}$,
$\varepsilon_1\diamond \varepsilon_2\in \mi{GOrdLit}_{{\mc L}^\#}$, $C\in \mi{GOrdCl}_{{\mc L}^\#}$).
Let $\upsilon\in \{p,\Cn,\varepsilon_1\diamond \varepsilon_2,C\}$.
Note that $p\in \mi{GPow}_A^{{\mc L}^\#}$ ($\Cn\in \mi{GConj}_A^{{\mc L}^\#}$, $\varepsilon_1\diamond \varepsilon_2\in \mi{GLit}_A^{{\mc L}^\#}$,
$\varepsilon_1\diamond \varepsilon_2\in \mi{GOrdLit}_A^{{\mc L}^\#}$, $C\in \mi{GOrdCl}_A^{{\mc L}^\#}$) if and only if
$\mi{atoms}(\upsilon)\cup \mi{tcons}(\upsilon)\cup \mi{qatoms}(\upsilon)\subseteq A$.

\subsection{Order hyperresolution rules}
\label{S4.1}

We assume that the reader is familiar with the standard notions and notation of substitutions.
In Appendix, Subsection \ref{S7.5}, we introduce a few definitions and denotations; some of them are slightly different from the standard ones, but found to be more convenient.
We shall assume a countably infinite set of fresh constant symbols $\tilde{\mbb{W}}=\{\tilde{w}_\mbbm{i} \,|\, \mbbm{i}\in \mbb{I}, \mi{ar}(\tilde{w}_\mbbm{i})=0\}$ such that
$\tilde{\mbb{W}}\cap (\mi{Func}_{\mc L}\cup \{\tilde{f}_0\})=\emptyset$.
Let $\{l_0,\dots,l_n\}, S\subseteq \mi{GOrdCl}_{\mc L}$ and ${\mc L}'$ be an expansion of ${\mc L}$.
$\{l_0,\dots,l_n\}$ is guarded with respect to $S$ iff 
$\{l_0,\dots,l_n\}\subseteq \mi{GOrdLit}_{\mi{GAtom}_{\mc L}\cup \{\gu\}\cup \overline{C}_{\mc L}\cup \mi{GQAtom}_{\mc L}}^{\mc L}$ does not contain contradictions, 
may contain tautologies only of the form $\Cn\gleq \gu$, $\Cn\in \mi{GConj}_{\mc L}$, and
$\{\gz\gle a \,|\, a\in \mi{atoms}(l_0,\dots,l_n)\cup \mi{qatoms}(l_0,\dots,l_n)\}\subseteq S$.
There exists a contradiction of $S$ iff
there exists $l^*\in S$ satisfying that $l^*\in \mi{GOrdLit}_{\mc L}$ is a contradiction,
or there exist $\{l_0,\dots,l_n\}\subseteq S$ being guarded with respect to $S$, 
$\{l_0,\dots,l_n\}\subseteq \mi{GOrdLit}_{\mi{GAtom}_{\mc L}\cup \{\gu\}\cup \overline{C}_{\mc L}\cup \mi{GQAtom}_{\mc L}}^{\mc L}$,
$\langle l_0\rangle,\dots,\langle l_n\rangle\in \mi{GLit}_{\mi{GAtom}_{\mc L}\cup \{\gu\}\cup \overline{C}_{\mc L}\cup \mi{GQAtom}_{\mc L}}^{\mc L}$, $r_0,\dots,r_n\in \mbb{Q}^+$ satisfying that
$\bigmult_{i=0}^n \langle l_i\rangle^{r_i}\in \mi{GLit}_{\mi{GAtom}_{\mc L}\cup \{\gu\}\cup \overline{C}_{\mc L}\cup \mi{GQAtom}_{\mc L}}^{\mc L}$ is a contradiction,
or there exists $\varepsilon_1^*\diamond^* \varepsilon_2^*\in S$, 
$\varepsilon_1^*\in \{\gu\}\cup \mi{GConj}_{\mc L}$, $\diamond^*\in \{\geql,\gleq\}$, $\varepsilon_2^*\in \{\gz\}\cup \mi{GConj}_{\mc L}$, satisfying that
$\{\gz\gle a \,|\, a\in \mi{atoms}(\varepsilon_1^*)\cup \mi{qatoms}(\varepsilon_1^*)\}\subseteq S$, and 
if $\varepsilon_2^*\in \mi{GConj}_{\mc L}$, there exists $a^*\in \mi{atoms}(\varepsilon_2^*)\cup \mi{qatoms}(\varepsilon_2^*)$ satisfying $a^*\geql \gz\in S$,
or there exist $\varepsilon^*\gle \Cn^*\in S$, $\varepsilon^*\in \{\gz\}\cup \mi{GConj}_{\mc L}$, $\Cn^*\in \mi{GConj}_{\mc L}$, and 
$a^*\in \mi{atoms}(\Cn^*)\cup \mi{qatoms}(\Cn^*)$ satisfying $a^*\geql \gz\in S$.
Let $c^r\in \mi{GPow}_{\overline{C}_{\mc L}}^{\mc L}$, $c\in \overline{C}_{\mc L}$, $r\in \mbb{Q}^+$, and 
$\Cn=p_0\swedge\cdots\swedge p_n\in \mi{GConj}_{\overline{C}_{\mc L}}^{\mc L}$, $p_i\in \mi{GPow}_{\overline{C}_{\mc L}}^{\mc L}$.
We denote $\underline{c^r}=\underline{c}^r\in (0,1)$ and $\underline{\Cn}=\underline{p_0}\fswedge\cdots\fswedge \underline{p_n}\in (0,1)$.
Let $S\subseteq \mi{OrdCl}_{\mc L}$.
We designate 
$\mi{GInst}_{{\mc L}'}(S)=\{C \,|\, C\in \mi{GOrdCl}_{{\mc L}'}\ \text{\it is an instance of}\ S\}$ and
$\mi{ordtcons}(S)=\{\gz\gle \gu\}\cup \{\gz\gle c \,|\, c\in \mi{tcons}(S)\cap \overline{C}_{\mc L}\}\cup \{c\gle \gu \,|\, c\in \mi{tcons}(S)\cap \overline{C}_{\mc L}\}\cup
                  \{\Cn_1\geql \Cn_2 \,|\, \Cn_i\in \mi{GConj}_{\mi{tcons}(S)\cap \overline{C}_{\mc L}}^{\mc L}, \mi{tcons}(\Cn_1)\cap \mi{tcons}(\Cn_2)=\emptyset, \underline{\Cn_1}=\underline{\Cn_2}\}\cup                   
                  \{\Cn_1\gle \Cn_2 \,|\, \Cn_i\in \mi{GConj}_{\mi{tcons}(S)\cap \overline{C}_{\mc L}}^{\mc L}, \mi{tcons}(\Cn_1)\cap \mi{tcons}(\Cn_2)=\emptyset, \underline{\Cn_1}<\underline{\Cn_2}\}\subseteq 
                  \mi{GOrdCl}_{\{\gz,\gu\}\cup (\mi{tcons}(S)\cap \overline{C}_{\mc L})}^{\mc L}$.
Note that $S\subseteq \mi{OrdCl}_{\mc L}\subseteq \mi{OrdCl}_{{\mc L}'}$;
$\gz\gle \gu\in \mi{ordtcons}(S)\neq \emptyset$ is unit; 
$\mi{tcons}(S)\subseteq \{\gz,\gu\}\cup \overline{C}_{\mc L}$,
$\mi{tcons}(\mi{ordtcons}(S))=\{\gz,\gu\}\cup \mi{tcons}(S)=\{\gz,\gu\}\cup (\mi{tcons}(S)\cap (\{\gz,\gu\}\cup \overline{C}_{\mc L}))=
                              \{\gz,\gu\}\cup (\mi{tcons}(S)\cap \{\gz,\gu\})\cup (\mi{tcons}(S)\cap \overline{C}_{\mc L})=
                              \{\gz,\gu\}\cup (\mi{tcons}(S)\cap \overline{C}_{\mc L})$.

We now introduce an order hyperresolution calculus.
Let $\kappa\geq 1$, ${\mc L}_{\kappa-1}$, ${\mc L}_\kappa$ be first-order languages,
$S_{\kappa-1}\subseteq \mi{GOrdCl}_{{\mc L}_{\kappa-1}}$, $S_\kappa\subseteq \mi{GOrdCl}_{{\mc L}_\kappa}$.
Order hyperresolution rules are defined with respect to $\kappa-1$, ${\mc L}_{\kappa-1}$, and $S_{\kappa-1}$.
There are eight rules, which can be divided into three groups.
The central order hyperresolution rule is the only one that eliminates order literals, and so the only one that can derive the empty order clause $\square$.
The order $\gz$-dichotomy, $\gu$-dichotomy, and dichotomy rules compare atoms, quantified atoms, and their products with $\gz$, $\gu$, and one another.
The order quantification and witnessing rules for $\forall$ and $\exists$ express the meaning of quantified atoms.
The rules of the last two groups only add order clauses which are true in every interpretation, or can be made true by a suitable interpretation of a fresh constant symbol.
The first rule is the central order hyperresolution one with an obvious intuition.
\begin{alignat}{1}
\ctag{ceq4hr0}{({\it Order hyperresolution rule})} \\[1mm]
\notag
& \dfrac{l_0\vee C_0,\dots,l_n\vee C_n\in S_{\kappa-1}}
        {\bigvee_{i=0}^n C_i\in S_\kappa}; \\[1mm]
\notag
& \begin{array}{l}
  l_0,\dots,l_n\in \mi{GOrdLit}_{{\mc L}_{\kappa-1}};\ 
  \text{\it for all}\ i<i'\leq n,\ l_i\vee C_i\neq l_{i'}\vee C_{i'}\ \text{\it and}\ l_i\neq l_{i'}; \\
  \{l_0,\dots,l_n\}\subseteq \mi{GOrdCl}_{{\mc L}_{\kappa-1}}\ \text{\it is minimal wrt.}\ \subseteq\ \text{\it which there exists a contradiction of}.
  \end{array}
\end{alignat}
We say that $\bigvee_{i=0}^n C_i$ is an order hyperresolvent of $l_0\vee C_0,\dots,l_n\vee C_n$.
In every premise $l_i\vee C_i$, one order literal $l_i$ is selected.
If there exists a contradiction of $\{l_0,\dots,l_n\}$, then $l_0,\dots,l_n$ cannot be true at the same time, and hence, at least one of the remainders $C_0,\dots,C_n$ must be true.
The number of premises is not fixed in advance.
Note that the guards $\gz\gle a$ needed for a contradiction are also among the selected order literals, and so they come from premises as well.
The condition on minimality ensures that every premise is indeed necessary for the contradiction.
\begin{alignat}{1}
\ctag{ceq4hr00}{({\it Order $\gz$-dichotomy rule})} \\[1mm]
\notag
& \dfrac{a\in \mi{atoms}(S_{\kappa-1})\cup \mi{qatoms}(S_{\kappa-1})}
        {a\geql \gz\vee \gz\gle a\in S_\kappa}.
\end{alignat}
$a\geql \gz\vee \gz\gle a$ is an order $\gz$-dichotomy resolvent of $a$.
\begin{alignat}{1}
\ctag{ceq4hr000}{({\it Order $\gu$-dichotomy rule})} \\[1mm]
\notag
& \dfrac{a\in \mi{atoms}(S_{\kappa-1})\cup \mi{qatoms}(S_{\kappa-1})}
        {a\gleq \gu\in S_\kappa}.
\end{alignat}
$a\gleq \gu$ is an order $\gu$-dichotomy resolvent of $a$.
The order $\gz$-dichotomy rule splits the reasoning into two cases: either $a$ is equal to $\gz$, or $a$ is greater than $\gz$ and can be cancelled in products.
In this way, the rule supplies the guards for the order hyperresolution rule.
The order $\gu$-dichotomy rule states the upper bound $\gu$ of truth values; 
the other alternative, $\gu\gle a$, is a contradiction and is omitted.
Multiplying an order literal by $(a\gleq \gu)^r$, $r\in \mbb{Q}^+$, adds the power $a^r$ to its left-hand side, while its right-hand side remains unchanged.
\begin{alignat}{1}
\ctag{ceq4hr0000}{({\it Order dichotomy rule})} \\[1mm]
\notag
& \dfrac{\begin{array}{l}
         \varepsilon_1, \varepsilon_2\in \{\gu\}\cup \mi{GConj}_{\mi{atoms}(S_{\kappa-1})\cup (\mi{tcons}(S_{\kappa-1})\cap \overline{C}_{\mc L})\cup \mi{qatoms}(S_{\kappa-1})}^{{\mc L}_{\kappa-1}}, \\
         \{\varepsilon_1,\varepsilon_2\}\not\subseteq \mi{GConj}_{\mi{tcons}(S_{\kappa-1})\cap \overline{C}_{\mc L}}^{\mc L}, \\
         (\mi{atoms}(\varepsilon_1)\cup \mi{tcons}(\varepsilon_1)\cup \mi{qatoms}(\varepsilon_1))\cap (\mi{atoms}(\varepsilon_2)\cup \mi{tcons}(\varepsilon_2)\cup \mi{qatoms}(\varepsilon_2))=\emptyset
         \end{array}}
        {\varepsilon_1\gleq \varepsilon_2\vee \varepsilon_2\gle \varepsilon_1\in S_\kappa}.
\end{alignat}
$\varepsilon_1\gleq \varepsilon_2\vee \varepsilon_2\gle \varepsilon_1$ is an order dichotomy resolvent of $\varepsilon_1$ and $\varepsilon_2$.
The order dichotomy rule reflects the linearity of the standard order on $[0,1]$.
It can be applied to arbitrary conjunctions of powers, not only to single atoms.
We may restrict ourselves to $\varepsilon_1$ and $\varepsilon_2$ without a common atom, truth constant, or quantified atom, since a common part can be cancelled under the respective guards.
Conjunctions consisting only of intermediate truth constants need not be compared by the rule, since their order is already given by $\mi{ordtcons}(S)$.
The rule is exploited in the proof of completeness, Theorem \ref{T3}: a set $\mbb{S}$ of order literals selected from all derived order clauses decides every such comparison.
\begin{alignat}{1}
\ctag{ceq4hr1}{({\it Order $\forall$-quantification rule})} \\[1mm]
\notag
& \dfrac{\forall x\, a\in \mi{qatoms}(S_{\kappa-1})}
        {\forall x\, a\gleq a\gamma\in S_\kappa}; \\[1mm]
\notag
& \begin{array}{l}
  a\in \mi{Atom}_{{\mc L}_{\kappa-1}}, t\in \mi{GTerm}_{{\mc L}_{\kappa-1}}, \\
  \gamma=x/t\in \mi{Subst}_{{\mc L}_{\kappa-1}}, \mi{dom}(\gamma)=\mi{vars}(a)=\{x\}.
  \end{array}
\end{alignat}
$\forall x\, a\gleq a\gamma$ is an order $\forall$-quantification resolvent of $\forall x\, a$.
\begin{alignat}{1}
\ctag{ceq4hr2}{({\it Order $\exists$-quantification rule})} \\[1mm]
\notag
& \dfrac{\exists x\, a\in \mi{qatoms}(S_{\kappa-1})}
        {a\gamma\gleq \exists x\, a\in S_\kappa}; \\[1mm]
\notag
& \begin{array}{l}
  a\in \mi{Atom}_{{\mc L}_{\kappa-1}}, t\in \mi{GTerm}_{{\mc L}_{\kappa-1}}, \\
  \gamma=x/t\in \mi{Subst}_{{\mc L}_{\kappa-1}}, \mi{dom}(\gamma)=\mi{vars}(a)=\{x\}.
  \end{array}
\end{alignat}
$a\gamma\gleq \exists x\, a$ is an order $\exists$-quantification resolvent of $\exists x\, a$.
The quantification rules correspond to the interpretation of the quantifiers by the infimum and supremum:
$\forall x\, a$ is a lower bound and $\exists x\, a$ is an upper bound of all the instances $a\gamma$.
The closed term $t$ may contain fresh constant symbols introduced by previous applications of the witnessing rules below.

We have that ${\mc L}$ is countable, and $\tilde{\mbb{W}}$ is countably infinite.
Then $\mi{GQAtom}_{{\mc L}\cup \tilde{\mbb{W}}}$ and $\{\gz,\gu\}\cup \mi{GPow}_{{\mc L}\cup \tilde{\mbb{W}}}$ are countable.
Hence, there exist $\chi_1\leq \omega$, a sequence $\pi_1 : \chi_1\longrightarrow \mi{GQAtom}_{{\mc L}\cup \tilde{\mbb{W}}}$ of $\mi{GQAtom}_{{\mc L}\cup \tilde{\mbb{W}}}$,
$2\leq \chi_2\leq \omega$, a sequence $\pi_2 : \chi_2\longrightarrow \{\gz,\gu\}\cup \mi{GPow}_{{\mc L}\cup \tilde{\mbb{W}}}$ of $\{\gz,\gu\}\cup \mi{GPow}_{{\mc L}\cup \tilde{\mbb{W}}}$.
\begin{alignat}{1}
\ctag{ceq4hr3}{({\it Order $\forall$-witnessing rule})} \\[1mm]
\notag
& \dfrac{\begin{array}{l}
         \forall x\, a\in \mi{qatoms}(S_{\kappa-1}), b\in \mi{atoms}(S_{\kappa-1})\cup \{\gu\}\cup (\mi{tcons}(S_{\kappa-1})\cap \overline{C}_{\mc L})\cup \mi{qatoms}(S_{\kappa-1}), \\
         r\in \mbb{Q}^+, \forall x\, a\neq b^r
         \end{array}}
        {a\gamma\gle b^r\vee b^r\gleq \forall x\, a\in S_\kappa}; \\[1mm]
\notag
& \begin{array}{l}
  a\in \mi{Atom}_{{\mc L}_{\kappa-1}}, 
  \tilde{w}_{(\pi_1^{-1}(\forall x\, a),\pi_2^{-1}(b^r))}\in \tilde{\mbb{W}}, \\
  \tilde{w}_{(\pi_1^{-1}(\forall x\, a),\pi_2^{-1}(b^r))}\in \mi{GTerm}_{{\mc L}_{\kappa-1}\cup \{\tilde{w}_{(\pi_1^{-1}(\forall x\, a),\pi_2^{-1}(b^r))}\}}, \\
  \gamma=x/\tilde{w}_{(\pi_1^{-1}(\forall x\, a),\pi_2^{-1}(b^r))}\in \mi{Subst}_{{\mc L}_{\kappa-1}\cup \{\tilde{w}_{(\pi_1^{-1}(\forall x\, a),\pi_2^{-1}(b^r))}\}}, 
  \mi{dom}(\gamma)=\mi{vars}(a)=\{x\}.
  \end{array}
\end{alignat}
$a\gamma\gle b^r\vee b^r\gleq \forall x\, a$ is an order $\forall$-witnessing resolvent of $\forall x\, a$ and $b^r$.
\begin{alignat}{1}
\ctag{ceq4hr4}{({\it Order $\exists$-witnessing rule})} \\[1mm]
\notag
& \dfrac{\begin{array}{l}
         \exists x\, a\in \mi{qatoms}(S_{\kappa-1}), b\in \mi{atoms}(S_{\kappa-1})\cup \{\gz\}\cup (\mi{tcons}(S_{\kappa-1})\cap \overline{C}_{\mc L})\cup \mi{qatoms}(S_{\kappa-1}), \\
         r\in \mbb{Q}^+, \exists x\, a\neq b^r
         \end{array}}
        {\exists x\, a\gleq b^r\vee b^r\gle a\gamma\in S_\kappa}; \\[1mm]
\notag
& \begin{array}{l}
  a\in \mi{Atom}_{{\mc L}_{\kappa-1}}, 
  \tilde{w}_{(\pi_1^{-1}(\exists x\, a),\pi_2^{-1}(b^r))}\in \tilde{\mbb{W}}, \\
  \tilde{w}_{(\pi_1^{-1}(\exists x\, a),\pi_2^{-1}(b^r))}\in \mi{GTerm}_{{\mc L}_{\kappa-1}\cup \{\tilde{w}_{(\pi_1^{-1}(\exists x\, a),\pi_2^{-1}(b^r))}\}}, \\
  \gamma=x/\tilde{w}_{(\pi_1^{-1}(\exists x\, a),\pi_2^{-1}(b^r))}\in \mi{Subst}_{{\mc L}_{\kappa-1}\cup \{\tilde{w}_{(\pi_1^{-1}(\exists x\, a),\pi_2^{-1}(b^r))}\}}, 
  \mi{dom}(\gamma)=\mi{vars}(a)=\{x\}.
  \end{array}
\end{alignat}
$\exists x\, a\gleq b^r\vee b^r\gle a\gamma$ is an order $\exists$-witnessing resolvent of $\exists x\, a$ and $b^r$.
The witnessing rules complement the quantification ones; they state that $\forall x\, a$ is the greatest lower bound and $\exists x\, a$ is the least upper bound of the instances.
If $\forall x\, a\gle b^r$, then $b^r$ is not a lower bound of the instances, and there must exist an instance which is less than $b^r$.
The fresh constant symbol $\tilde{w}_{(\pi_1^{-1}(\forall x\, a),\pi_2^{-1}(b^r))}$ denotes an element of the universum witnessing this fact.
Dually, if $b^r\gle \exists x\, a$, then there must exist an instance which is greater than $b^r$.
We do not assume that the infimum or supremum is attained; the witness depends on $b^r$, and different powers may have different witnesses.
The indexing of fresh constant symbols by the sequences $\pi_1$ and $\pi_2$ assigns to every pair of a quantified atom and a power its own constant symbol, 
so a repeated application of a witnessing rule to the same pair yields the same order clause.

Note that the order hyperresolution rules (\cref{ceq4hr0})--(\cref{ceq4hr4}) are sound with respect to satisfiability;
on condition that ${\mc L}_\kappa$ is an expansion of ${\mc L}_{\kappa-1}$,
for every model ${\mf A}$ of $S_{\kappa-1}\subseteq \mi{GOrdCl}_{{\mc L}_{\kappa-1}}$ of ${\mc L}_{\kappa-1}$ and every order hyperresolution rule ${\mc R}$,
there exists an expansion ${\mf A}'$ of ${\mf A}$ to ${\mc L}_\kappa$ such that 
${\mf A}'$ is a model of the consequent $C\in S_\kappa\subseteq \mi{GOrdCl}_{{\mc L}_\kappa}$ of ${\mc R}$.

We put ${\mc L}_0={\mc L}$ and $S_0=\emptyset\subseteq \mi{GOrdCl}_{{\mc L}_0}$.
Let ${\mc D}=C_1,\dots,C_\lambda$, $C_\kappa\in \mi{GOrdCl}_{{\mc L}\cup \tilde{\mbb{W}}}$, $\lambda\geq 1$.
${\mc D}$ is a deduction of $C_\lambda$ from $S$ by order hyperresolution iff, 
for all $1\leq \kappa\leq \lambda$, 
$C_\kappa\in \mi{ordtcons}(S)\cup \mi{GInst}_{{\mc L}_{\kappa-1}}(S)$
or there exist $1\leq j_1,\dots,j_m\leq \kappa-1$ satisfying that $C_\kappa$ is an order resolvent of $C_{j_1},\dots,C_{j_m}\in S_{\kappa-1}$ 
applying Rule (\cref{ceq4hr0}) ((\cref{ceq4hr00}), (\cref{ceq4hr000}), (\cref{ceq4hr0000}), (\cref{ceq4hr1}), (\cref{ceq4hr2}), (\cref{ceq4hr3}), (\cref{ceq4hr4})) 
with respect to $\kappa-1$, ${\mc L}_{\kappa-1}$, and $S_{\kappa-1}$.
${\mc L}_\kappa$ and $S_\kappa$ are defined by recursion on $1\leq \kappa\leq \lambda$ as follows:
\begin{alignat*}{1}
{\mc L}_\kappa &= \left\{\begin{array}{ll}
                         {\mc L}_{\kappa-1}\cup \{\tilde{w}\}, \tilde{w}\in \tilde{\mbb{W}}, 
                                                               &\ \text{\it in case of applying Rule}\ \text{(\cref{ceq4hr3})}\ \text{\it or}\ \text{(\cref{ceq4hr4})}, \\[1mm]
                         {\mc L}_{\kappa-1}                    &\ \text{\it else};
                         \end{array}
                  \right. \\[1mm]
S_\kappa       &= S_{\kappa-1}\cup \{C_\kappa\}\subseteq \mi{GOrdCl}_{{\mc L}_\kappa}.
\end{alignat*}
Note that for all $\kappa'\leq \kappa\leq \lambda$, 
${\mc L}_\kappa$ is an expansion of ${\mc L}_{\kappa'}$ and of ${\mc L}$; 
${\mc L}_\kappa$ is a reduct of ${\mc L}\cup \tilde{\mbb{W}}$;
$\mi{Func}_{{\mc L}_\kappa}\cap \tilde{\mbb{W}}\subseteq_{\mc F} \tilde{\mbb{W}}$,
$S_\kappa=\{C_1,\dots,C_\kappa\}\subseteq \mi{GOrdCl}_{{\mc L}_\kappa}\subseteq \mi{GOrdCl}_{{\mc L}\cup \tilde{\mbb{W}}}$,
$S_{\kappa'}\subseteq S_\kappa$.
${\mc D}$ is a refutation of $S$ iff $C_\lambda=\square$.
We denote
\begin{alignat*}{1}
\mi{clo}^{\mc H}(S) &= \{C \,|\, \text{\it there exists a deduction of}\ C\ \text{\it from}\ S \\ 
                    &\phantom{\mbox{}=\{C \,|\, \mbox{}}
                                 \text{\it by order hyperresolution}\}\subseteq \mi{GOrdCl}_{{\mc L}\cup \tilde{\mbb{W}}}.
\end{alignat*}
Note that $\gz\gle \gu\in \mi{ordtcons}(S)\subseteq \mi{clo}^{\mc H}(S)\neq \emptyset$,
$\mi{tcons}(\mi{ordtcons}(S))=\mi{tcons}(\mi{clo}^{\mc H}(S))$;
for all $\kappa\leq \lambda$, $\mi{tcons}(S_\kappa)\subseteq \{\gz,\gu\}\cup \mi{tcons}(S)$ and $S_\kappa=\{C_1,\dots,C_\kappa\}\subseteq \mi{clo}^{\mc H}(S)$.

\subsection{Refutational soundness and completeness}
\label{S4.2}

We are in a position to prove the refutational soundness and completeness of the order hyperresolution calculus.
At first, we list some auxiliary lemmata.

\begin{lemma}[Reduction Lemma]
\label{le7}
Let $S\subseteq \mi{OrdCl}_{\mc L}$.
Let $\{(\bigvee_{j=0}^{m_i} \varepsilon_j^i\diamond_j^i \upsilon_j^i)\vee C_i \,|\, \varepsilon_j^i, \upsilon_j^i\in \{\gz,\gu\}\cup \mi{GConj}_{{\mc L}\cup \tilde{\mbb{W}}}, 
                                                                                    \diamond_j^i\in \{\geql,\gleq,\gle\}, i\leq n\}\subseteq \mi{clo}^{\mc H}(S)$ such that 
for all ${\mc S}\in {\mc S}\mi{el}(\{\{j \,|\, j\leq m_i\}_i \,|\, i\leq n\})$, there exists a contradiction 
of $\{\varepsilon_{{\mc S}(i)}^i\diamond_{{\mc S}(i)}^i \upsilon_{{\mc S}(i)}^i \,|\, \varepsilon_{{\mc S}(i)}^i, \upsilon_{{\mc S}(i)}^i\in \{\gz,\gu\}\cup \mi{GConj}_{{\mc L}\cup \tilde{\mbb{W}}}, 
                                                                                      \diamond_{{\mc S}(i)}^i\in \{\geql,\gleq,\gle\}, i\leq n\}\subseteq \mi{GOrdCl}_{{\mc L}\cup \tilde{\mbb{W}}}$.
There exists $\emptyset\neq I^*\subseteq \{0,\dots,n\}$ such that $\bigvee_{i\in I^*} C_i\in \mi{clo}^{\mc H}(S)$.
\end{lemma}

\begin{proof}
The proof is technical, analogous to the proof of Proposition 2 in \cite{Guller2009}, cf. Appendix, Subsection \ref{S7.6}.
\qed
\end{proof}

\begin{lemma}[Unit Lemma]
\label{le8}
Let $S\subseteq \mi{OrdCl}_{\mc L}$.
Let $\square\not\in \mi{clo}^{\mc H}(S)=
                    \{\bigvee_{j=0}^{m_\iota} \varepsilon_j^\iota\diamond_j^\iota \upsilon_j^\iota \,|\, \varepsilon_j^\iota, \upsilon_j^\iota\in \{\gz,\gu\}\cup \mi{GConj}_{{\mc L}\cup \tilde{\mbb{W}}},
                                                                                                         \diamond_j^\iota\in \{\geql,\gleq,\gle\}, \iota<\gamma\}\subseteq \mi{GOrdCl}_{{\mc L}\cup \tilde{\mbb{W}}}$, $\gamma\leq \omega$.
There exists ${\mc S}^*\in {\mc S}\mi{el}(\{\{j \,|\, j\leq m_\iota\}_\iota \,|\, \iota<\gamma\})$ such that there does not exist a contradiction 
of $\{\varepsilon_{{\mc S}^*(\iota)}^\iota\diamond_{{\mc S}^*(\iota)}^\iota \upsilon_{{\mc S}^*(\iota)}^\iota \,|\, \varepsilon_{{\mc S}^*(\iota)}^\iota, \upsilon_{{\mc S}^*(\iota)}^\iota\in \{\gz,\gu\}\cup \mi{GConj}_{{\mc L}\cup \tilde{\mbb{W}}},
                                                                                                                    \diamond_{{\mc S}^*(\iota)}^\iota\in \{\geql,\gleq,\gle\}, \iota<\gamma\}\subseteq \mi{GOrdCl}_{{\mc L}\cup \tilde{\mbb{W}}}$.
\end{lemma}

\begin{proof}
The proof is technical, a straightforward consequence of K\"{o}nig's Lemma and Lemma \ref{le7}, cf. Appendix, Subsection \ref{S7.7}.
\qed
\end{proof}

Let $S\subseteq \mi{OrdCl}_{\mc L}$ and $\square\not\in \mi{clo}^{\mc H}(S)$.
We have that ${\mc L}$ is countable, and $\tilde{\mbb{W}}$ is countably infinite.
Then $\mi{GOrdCl}_{{\mc L}\cup \tilde{\mbb{W}}}$ is countable;
$\emptyset\neq \mi{clo}^{\mc H}(S)\subseteq \mi{GOrdCl}_{{\mc L}\cup \tilde{\mbb{W}}}$ is countable;
there exists $1\leq \gamma\leq \omega$ satisfying
$\square\not\in \mi{clo}^{\mc H}(S)=
                \{\bigvee_{j=0}^{m_\iota} \varepsilon_j^\iota\diamond_j^\iota \upsilon_j^\iota \,|\, \varepsilon_j^\iota, \upsilon_j^\iota\in \{\gz,\gu\}\cup \mi{GConj}_{{\mc L}\cup \tilde{\mbb{W}}},
                                                                                                     \diamond_j^\iota\in \{\geql,\gleq,\gle\}, \iota<\gamma\}\subseteq \mi{GOrdCl}_{{\mc L}\cup \tilde{\mbb{W}}}$.
Let ${\mc S}^*\in {\mc S}\mi{el}(\{\{j \,|\, j\leq m_\iota\}_\iota \,|\, \iota<\gamma\})$ such that
there does not exist a contradiction of $\{\varepsilon_{{\mc S}^*(\iota)}^\iota\diamond_{{\mc S}^*(\iota)}^\iota \upsilon_{{\mc S}^*(\iota)}^\iota \,|\, \varepsilon_{{\mc S}^*(\iota)}^\iota, \upsilon_{{\mc S}^*(\iota)}^\iota\in \{\gz,\gu\}\cup \mi{GConj}_{{\mc L}\cup \tilde{\mbb{W}}},
                                                                                                                                                         \diamond_{{\mc S}^*(\iota)}^\iota\in \{\geql,\gleq,\gle\}, \iota<\gamma\}\subseteq \mi{GOrdCl}_{{\mc L}\cup \tilde{\mbb{W}}}$.
We put 
$\mbb{S}=\{\varepsilon_{{\mc S}^*(\iota)}^\iota\diamond_{{\mc S}^*(\iota)}^\iota \upsilon_{{\mc S}^*(\iota)}^\iota \,|\, \varepsilon_{{\mc S}^*(\iota)}^\iota, \upsilon_{{\mc S}^*(\iota)}^\iota\in \{\gz,\gu\}\cup \mi{GConj}_{{\mc L}\cup \tilde{\mbb{W}}},
                                                                                                                         \diamond_{{\mc S}^*(\iota)}^\iota\in \{\geql,\gleq,\gle\}, \iota<\gamma\}\subseteq \mi{GOrdCl}_{{\mc L}\cup \tilde{\mbb{W}}}$.
Hence, 
$\mi{ordtcons}(S)\subseteq \mi{clo}^{\mc H}(S)=\{\bigvee_{j=0}^{m_\iota} \varepsilon_j^\iota\diamond_j^\iota \upsilon_j^\iota \,|\, \varepsilon_j^\iota, \upsilon_j^\iota\in \{\gz,\gu\}\cup \mi{GConj}_{{\mc L}\cup \tilde{\mbb{W}}},
                                                                                                                                    \diamond_j^\iota\in \{\geql,\gleq,\gle\}, \iota<\gamma\}$ is unit;
for all $C\in \mi{ordtcons}(S)$, there exists $\iota^*<\gamma$ satisfying $C=\varepsilon_{{\mc S}^*(\iota^*)}^{\iota^*}\diamond_{{\mc S}^*(\iota^*)}^{\iota^*} \upsilon_{{\mc S}^*(\iota^*)}^{\iota^*}\in \mbb{S}$;
$\gz\gle \gu\in \mi{ordtcons}(S)\subseteq \mbb{S}\neq \emptyset$,
$\gamma\leq \omega$;
$\mbb{S}$ is countable and unit;
there does not exist a contradiction of $\mbb{S}$.
Let ${\mc L}$ contain at least one constant symbol.
Hence, there exists $\mi{cn}^*\in \mi{Func}_{\mc L}$, $\mi{ar}_{\mc L}(\mi{cn}^*)=0$.
We put 
\begin{alignat*}{1}
\tilde{\mbb{W}}^* &= \mi{funcs}(\mbb{S})\cap \tilde{\mbb{W}}, \\
{\mc U}_{\mf M}   &= \mi{GTerm}_{{\mc L}\cup \tilde{\mbb{W}}^*}\neq \emptyset, \\[1mm]
{\mc A}^\gu       &= \mi{atoms}(\mbb{S})\cup \{\gu\}\cup (\mi{tcons}(\mbb{S})\cap \overline{C}_{\mc L})\cup \mi{qatoms}(\mbb{S})\subseteq \\
                  &\phantom{\mbox{}=\mbox{}}
                     \mi{GAtom}_{{\mc L}\cup \tilde{\mbb{W}}^*}\cup \{\gu\}\cup \overline{C}_{\mc L}\cup \mi{GQAtom}_{{\mc L}\cup \tilde{\mbb{W}}^*}, \\[1mm]
{\mc A}           &= \mi{atoms}(\mbb{S})\cup \mi{tcons}(\mbb{S})\cup \mi{qatoms}(\mbb{S})\subseteq 
                     \mi{GAtom}_{{\mc L}\cup \tilde{\mbb{W}}^*}\cup \{\gz,\gu\}\cup \overline{C}_{\mc L}\cup \mi{GQAtom}_{{\mc L}\cup \tilde{\mbb{W}}^*}.
\end{alignat*}
Note that
$\mi{funcs}(\mbb{S})\subseteq \mi{funcs}(\mi{clo}^{\mc H}(S))\subseteq \mi{Func}_{\mc L}\cup \tilde{\mbb{W}}$,
$\mi{Func}_{\mc L}\cap \tilde{\mbb{W}}^*=\mi{Func}_{\mc L}\cap \mi{funcs}(\mbb{S})\cap \tilde{\mbb{W}}=\tilde{\mbb{W}}\cap (\mi{Func}_{\mc L}\cup \{\tilde{f}_0\})=\emptyset$;
$\mi{cn}^*\in \mi{Func}_{\mc L}$, $\mi{ar}_{\mc L}(\mi{cn}^*)=0$, $\mi{cn}^*\in {\mc U}_{\mf M}=\mi{GTerm}_{{\mc L}\cup \tilde{\mbb{W}}^*}\neq \emptyset$;
we have that $\mbb{S}$ is countable;
$\mi{funcs}(\mbb{S})=\mi{funcs}(\mbb{S})\cap (\mi{Func}_{\mc L}\cup \tilde{\mbb{W}})=
                     (\mi{funcs}(\mbb{S})\cap \mi{Func}_{\mc L})\cup (\mi{funcs}(\mbb{S})\cap \tilde{\mbb{W}})\subseteq \mi{Func}_{\mc L}\cup \tilde{\mbb{W}}^*$,
$\mi{preds}(\mbb{S})\subseteq \mi{preds}(\mi{clo}^{\mc H}(S))\subseteq \mi{Pred}_{\mc L}$;
$\mi{atoms}(\mbb{S})\subseteq \mi{GAtom}_{{\mc L}\cup \tilde{\mbb{W}}^*}$ and $\mi{qatoms}(\mbb{S})\subseteq \mi{GQAtom}_{{\mc L}\cup \tilde{\mbb{W}}^*}$ are countable;
$\mi{tcons}(\mbb{S})\cap \overline{C}_{\mc L}\subseteq \mi{tcons}(\mbb{S})\subseteq \{\gz,\gu\}\cup \overline{C}_{\mc L}$ are countable;
${\mc A}^\gu=\mi{atoms}(\mbb{S})\cup \{\gu\}\cup (\mi{tcons}(\mbb{S})\cap \overline{C}_{\mc L})\cup \mi{qatoms}(\mbb{S})\subseteq 
             \mi{GAtom}_{{\mc L}\cup \tilde{\mbb{W}}^*}\cup \{\gu\}\cup \overline{C}_{\mc L}\cup \mi{GQAtom}_{{\mc L}\cup \tilde{\mbb{W}}^*}$ is countable;
${\mc A}=\mi{atoms}(\mbb{S})\cup \mi{tcons}(\mbb{S})\cup \mi{qatoms}(\mbb{S})\subseteq 
         \mi{GAtom}_{{\mc L}\cup \tilde{\mbb{W}}^*}\cup \{\gz,\gu\}\cup \overline{C}_{\mc L}\cup \mi{GQAtom}_{{\mc L}\cup \tilde{\mbb{W}}^*}$ is countable;
$\mi{GConj}_{{\mc A}^\gu}^{{\mc L}\cup \tilde{\mbb{W}}^*}=\mi{GConj}_{\mc A}^{{\mc L}\cup \tilde{\mbb{W}}^*}\subseteq \mi{GConj}_{{\mc L}\cup \tilde{\mbb{W}}^*}$ are countable;
${\mc L}\cup \tilde{\mbb{W}}^*$ is a reduct of ${\mc L}\cup \tilde{\mbb{W}}$;
for $\varepsilon_1, \varepsilon_2\in \{\gz,\gu\}\cup \mi{GConj}_{{\mc L}\cup \tilde{\mbb{W}}^*}$ and $\diamond\in \{\geql,\gleq,\gle\}$,
$\varepsilon_1, \varepsilon_2\in \{\gu\}\cup \mi{GConj}_{{\mc A}^\gu}^{{\mc L}\cup \tilde{\mbb{W}}^*}=(\{\gz,\gu\}\cap {\mc A}^\gu)\cup \mi{GConj}_{{\mc A}^\gu}^{{\mc L}\cup \tilde{\mbb{W}}^*}$
if and only if 
$\varepsilon_1\diamond \varepsilon_2\in \mi{GLit}_{{\mc A}^\gu}^{{\mc L}\cup \tilde{\mbb{W}}^*}\ (\mi{GOrdLit}_{{\mc A}^\gu}^{{\mc L}\cup \tilde{\mbb{W}}^*})$.

Let $\varepsilon_1, \varepsilon_2\in \{\gu\}\cup \mi{GConj}_{{\mc A}^\gu}^{{\mc L}\cup \tilde{\mbb{W}}^*}$ and $\diamond\in \{\geql,\gleq,\gle\}$.
We define six auxiliary operators as follows:
\begin{IEEEeqnarray*}{RL}
\IEEEeqnarraymulticol{2}{l}{
\# : (\mi{GAtom}_{{\mc L}\cup \tilde{\mbb{W}}^*}\cup \overline{C}_{\mc L}\cup \mi{GQAtom}_{{\mc L}\cup \tilde{\mbb{W}}^*})\times (\{\gu\}\cup \mi{GLit}_{{\mc A}^\gu}^{{\mc L}\cup \tilde{\mbb{W}}^*})\longrightarrow \mbb{Q};} \\[1mm]
\#(a,\gu)                                           &= 0; \\[1mm]
\#(a,\varepsilon_1\diamond \varepsilon_2)           &= \left\{\begin{array}{ll}
                                                              r_2-r_1 &\ \text{\it if}\ a^{r_1}\in \varepsilon_1\in \mi{GConj}_{{\mc A}^\gu}^{{\mc L}\cup \tilde{\mbb{W}}^*}, 
                                                                                        a^{r_2}\in \varepsilon_2\in \mi{GConj}_{{\mc A}^\gu}^{{\mc L}\cup \tilde{\mbb{W}}^*}, \\
                                                                      &\ \phantom{\text{\it if}\ \mbox{}}
                                                                                        r_1, r_2\in \mbb{Q}^+, \\[1mm]
                                                              -r_1    &\ \text{\it if}\ a^{r_1}\in \varepsilon_1\in \mi{GConj}_{{\mc A}^\gu}^{{\mc L}\cup \tilde{\mbb{W}}^*}, r_1\in \mbb{Q}^+, \\
                                                                      &\ \phantom{\text{\it if}\ \mbox{}}
                                                                                        a\not\in \mi{atoms}(\varepsilon_2)\cup \mi{tcons}(\varepsilon_2)\cup \mi{qatoms}(\varepsilon_2), \\[1mm]
                                                              r_2     &\ \text{\it if}\ a\not\in \mi{atoms}(\varepsilon_1)\cup \mi{tcons}(\varepsilon_1)\cup \mi{qatoms}(\varepsilon_1), \\
                                                                      &\ \phantom{\text{\it if}\ \mbox{}}
                                                                                        a^{r_2}\in \varepsilon_2\in \mi{GConj}_{{\mc A}^\gu}^{{\mc L}\cup \tilde{\mbb{W}}^*}, r_2\in \mbb{Q}^+, \\[1mm]
                                                              0       &\ \text{\it if}\ a\not\in \mi{atoms}(\varepsilon_1)\cup \mi{tcons}(\varepsilon_1)\cup \mi{qatoms}(\varepsilon_1), \\
                                                                      &\ \phantom{\text{\it if}\ \mbox{}}
                                                                                        a\not\in \mi{atoms}(\varepsilon_2)\cup \mi{tcons}(\varepsilon_2)\cup \mi{qatoms}(\varepsilon_2);
                                                              \end{array}
                                                       \right. \\[1mm]
\mi{rcd}^-(\gu)                                     &= \emptyset; \\[1mm]
\mi{rcd}^-(\varepsilon_1\diamond \varepsilon_2)     &= \{a^r \,|\, a\in \mi{atoms}(\varepsilon_1)\cup (\mi{tcons}(\varepsilon_1)\cap \overline{C}_{\mc L})\cup \mi{qatoms}(\varepsilon_1), \\
                                                    &\phantom{\mbox{}=\{a^r \,|\, \mbox{}}
                                                                   r=-\#(a,\varepsilon_1\diamond \varepsilon_2)\in \mbb{Q}^+\}; \\[1mm]
                                                    &\subseteq_{\mc F} \mi{GPow}_{{\mc A}^\gu}^{{\mc L}\cup \tilde{\mbb{W}}^*}; \\[1mm]
\mi{reduced}^-(\gu)                                 &= \gu; \\[1mm]
\mi{reduced}^-(\varepsilon_1\diamond \varepsilon_2) &= \left\{\begin{array}{ll}
                                                              \gu                                             &\ \text{\it if}\ \mi{rcd}^-(\varepsilon_1\diamond \varepsilon_2)=\emptyset, \\[1mm]
                                                              \mi{rcd}^-(\varepsilon_1\diamond \varepsilon_2) &\ \text{\it if}\ \mi{rcd}^-(\varepsilon_1\diamond \varepsilon_2)\neq \emptyset;
                                                              \end{array}
                                                       \right. \\[1mm]
                                                    &\in \{\gu\}\cup \mi{GConj}_{{\mc A}^\gu}^{{\mc L}\cup \tilde{\mbb{W}}^*}; \\[1mm]
\mi{rcd}^+(\gu)                                     &= \emptyset; \\[1mm]
\mi{rcd}^+(\varepsilon_1\diamond \varepsilon_2)     &= \{a^r \,|\, a\in \mi{atoms}(\varepsilon_2)\cup (\mi{tcons}(\varepsilon_2)\cap \overline{C}_{\mc L})\cup \mi{qatoms}(\varepsilon_2), \\
                                                    &\phantom{\mbox{}=\{a^r \,|\, \mbox{}}
                                                                   r=\#(a,\varepsilon_1\diamond \varepsilon_2)\in \mbb{Q}^+\}; \\[1mm]
                                                    &\subseteq_{\mc F} \mi{GPow}_{{\mc A}^\gu}^{{\mc L}\cup \tilde{\mbb{W}}^*}; \\[1mm]
\mi{reduced}^+(\gu)                                 &= \gu; \\[1mm]
\mi{reduced}^+(\varepsilon_1\diamond \varepsilon_2) &= \left\{\begin{array}{ll}
                                                              \gu                                             &\ \text{\it if}\ \mi{rcd}^+(\varepsilon_1\diamond \varepsilon_2)=\emptyset, \\[1mm]
                                                              \mi{rcd}^+(\varepsilon_1\diamond \varepsilon_2) &\ \text{\it if}\ \mi{rcd}^+(\varepsilon_1\diamond \varepsilon_2)\neq \emptyset; 
                                                              \end{array}
                                                       \right. \\[1mm]
                                                    &\in \{\gu\}\cup \mi{GConj}_{{\mc A}^\gu}^{{\mc L}\cup \tilde{\mbb{W}}^*}; \\[1mm]
\mi{reduced}(\gu)                                   &= \gu; \\
\mi{reduced}(\varepsilon_1\diamond \varepsilon_2)   &= \mi{reduced}^-(\varepsilon_1\diamond \varepsilon_2)\diamond \mi{reduced}^+(\varepsilon_1\diamond \varepsilon_2); \\
                                                    &\in \{\gu\}\cup \mi{GLit}_{{\mc A}^\gu}^{{\mc L}\cup \tilde{\mbb{W}}^*}.
\end{IEEEeqnarray*}
Note that $\varepsilon_1, \varepsilon_2\in \{\gu\}\cup \mi{GConj}_{{\mc A}^\gu}^{{\mc L}\cup \tilde{\mbb{W}}^*}$,
$\mi{atoms}(\varepsilon_1)\cup \mi{tcons}(\varepsilon_1)\cup \mi{qatoms}(\varepsilon_1), \mi{atoms}(\varepsilon_2)\cup \mi{tcons}(\varepsilon_2)\cup \mi{qatoms}(\varepsilon_2)\subseteq {\mc A}^\gu$;
for all $a^r\in \mi{rcd}^-(\varepsilon_1\diamond \varepsilon_2)$, 
$a\in \mi{atoms}(\varepsilon_1)\cup (\mi{tcons}(\varepsilon_1)\cap \overline{C}_{\mc L})\cup \mi{qatoms}(\varepsilon_1)\subseteq {\mc A}^\gu$, $r\in \mbb{Q}^+$, 
$a^r\in \mi{GPow}_{{\mc A}^\gu}^{{\mc L}\cup \tilde{\mbb{W}}^*}$;
$\mi{rcd}^-(\varepsilon_1\diamond \varepsilon_2)\subseteq_{\mc F} \mi{GPow}_{{\mc A}^\gu}^{{\mc L}\cup \tilde{\mbb{W}}^*}$;
if $\mi{rcd}^-(\varepsilon_1\diamond \varepsilon_2)=\emptyset$, $\mi{reduced}^-(\varepsilon_1\diamond \varepsilon_2)=\gu$;
if $\mi{rcd}^-(\varepsilon_1\diamond \varepsilon_2)\neq \emptyset$,  
for all $a_1^{r_1}, a_2^{r_2}\in \mi{rcd}^-(\varepsilon_1\diamond \varepsilon_2)$, 
$a_1, a_2\in \mi{atoms}(\varepsilon_1)\cup (\mi{tcons}(\varepsilon_1)\cap \overline{C}_{\mc L})\cup \mi{qatoms}(\varepsilon_1)$, $r_1, r_2\in \mbb{Q}^+$, satisfying 
$a_1^{r_1}\neq a_2^{r_2}$, $a_1\neq a_2$;
$\mi{reduced}^-(\varepsilon_1\diamond \varepsilon_2)=\mi{rcd}^-(\varepsilon_1\diamond \varepsilon_2)\in \mi{GConj}_{{\mc A}^\gu}^{{\mc L}\cup \tilde{\mbb{W}}^*}$;
$\mi{reduced}^-(\varepsilon_1\diamond \varepsilon_2)\in \{\gu\}\cup \mi{GConj}_{{\mc A}^\gu}^{{\mc L}\cup \tilde{\mbb{W}}^*}$;
for all $a^r\in \mi{rcd}^+(\varepsilon_1\diamond \varepsilon_2)$, 
$a\in \mi{atoms}(\varepsilon_2)\cup (\mi{tcons}(\varepsilon_2)\cap \overline{C}_{\mc L})\cup \mi{qatoms}(\varepsilon_2)\subseteq {\mc A}^\gu$, $r\in \mbb{Q}^+$, 
$a^r\in \mi{GPow}_{{\mc A}^\gu}^{{\mc L}\cup \tilde{\mbb{W}}^*}$;
$\mi{rcd}^+(\varepsilon_1\diamond \varepsilon_2)\subseteq_{\mc F} \mi{GPow}_{{\mc A}^\gu}^{{\mc L}\cup \tilde{\mbb{W}}^*}$;
if $\mi{rcd}^+(\varepsilon_1\diamond \varepsilon_2)=\emptyset$, $\mi{reduced}^+(\varepsilon_1\diamond \varepsilon_2)=\gu$;
if $\mi{rcd}^+(\varepsilon_1\diamond \varepsilon_2)\neq \emptyset$, 
for all $a_1^{r_1}, a_2^{r_2}\in \mi{rcd}^+(\varepsilon_1\diamond \varepsilon_2)$, 
$a_1, a_2\in \mi{atoms}(\varepsilon_2)\cup (\mi{tcons}(\varepsilon_2)\cap \overline{C}_{\mc L})\cup \mi{qatoms}(\varepsilon_2)$, $r_1, r_2\in \mbb{Q}^+$, satisfying 
$a_1^{r_1}\neq a_2^{r_2}$, $a_1\neq a_2$;
$\mi{reduced}^+(\varepsilon_1\diamond \varepsilon_2)=\mi{rcd}^+(\varepsilon_1\diamond \varepsilon_2)\in \mi{GConj}_{{\mc A}^\gu}^{{\mc L}\cup \tilde{\mbb{W}}^*}$;
$\mi{reduced}^+(\varepsilon_1\diamond \varepsilon_2)\in \{\gu\}\cup \mi{GConj}_{{\mc A}^\gu}^{{\mc L}\cup \tilde{\mbb{W}}^*}$;
$\mi{reduced}(\gu)=\gu$,
$\mi{reduced}(\varepsilon_1\diamond \varepsilon_2)=\mi{reduced}^-(\varepsilon_1\diamond \varepsilon_2)\diamond \mi{reduced}^+(\varepsilon_1\diamond \varepsilon_2)\in \mi{GLit}_{{\mc A}^\gu}^{{\mc L}\cup \tilde{\mbb{W}}^*}$;
$\mi{reduced}(\varepsilon_1\diamond \varepsilon_2)\in \{\gu\}\cup \mi{GLit}_{{\mc A}^\gu}^{{\mc L}\cup \tilde{\mbb{W}}^*}$.
From an input literal, we compute a reduced form $\upsilon_1\diamond^\# \upsilon_2$, $\upsilon_i\in \{\gu\}\cup \mi{GConj}_{{\mc A}^\gu}^{{\mc L}\cup \tilde{\mbb{W}}^*}$, $\diamond^\#\in \{\geql,\gleq,\gle\}$, of it, 
$(\mi{atoms}(\upsilon_1)\cup (\mi{tcons}(\upsilon_1)\cap \overline{C}_{\mc L})\cup \mi{qatoms}(\upsilon_1))\cap (\mi{atoms}(\upsilon_2)\cup (\mi{tcons}(\upsilon_2)\cap \overline{C}_{\mc L})\cup \mi{qatoms}(\upsilon_2))=\emptyset$.
For example, $\mi{reduced}(a^{3.3}\swedge b^{2.4}\geql a^{2.7}\swedge c^{3.5})=a^{0.6}\swedge b^{2.4}\geql c^{3.5}$, $\mi{reduced}(a^3\gle \gu)=a^3\gle \gu$,
$\mi{reduced}(a^{3.1}\gleq a^{4.2}\swedge c)=\gu\gleq a^{1.1}\swedge c$, $\mi{reduced}(a^3\gle a^3)=\gu\gle \gu$,
$a, b, c\in \mi{GAtom}_{{\mc L}\cup \tilde{\mbb{W}}^*}\cup \overline{C}_{\mc L}\cup \mi{GQAtom}_{{\mc L}\cup \tilde{\mbb{W}}^*}$.

Let $A\subseteq \mi{GOrdCl}_{\mc A}^{{\mc L}\cup \tilde{\mbb{W}}^*}$ be unit, and ${\mf A}^*$ be a model of $\mbb{S}$ of ${\mc L}\cup \tilde{\mbb{W}}$.
We denote
\begin{alignat*}{1}
\langle \mi{ordtcons}(S)\rangle &= \{\langle l\rangle \,|\, l\in \mi{ordtcons}(S)\}\subseteq \mi{GLit}_{\mi{tcons}(\mbb{S})}^{\mc L}, \\
\langle A\rangle                &= \{\langle l\rangle \,|\, l\in A\}\subseteq \mi{GLit}_{\mc A}^{{\mc L}\cup \tilde{\mbb{W}}^*}, \\[1mm]
\mi{clo}                        &= \{l \,|\, \text{\it there exist}\ \{l_0,\dots,l_n\}\subseteq \mbb{S}\ \text{\it being guarded wrt.}\ \mbb{S}, \\ 
                                &\phantom{\mbox{}=\{l \,|\, \text{\it there exist}\ \mbox{}}
                                                                     \langle l_0\rangle,\dots,\langle l_n\rangle\in \langle \mbb{S}\rangle, \\
                                &\phantom{\mbox{}=\{l \,|\, \text{\it there exist}\ \mbox{}}
                                                                     r_0,\dots,r_n\in \mbb{Q}^+\ \text{\it such that} \\ 
                                &\phantom{\mbox{}=\{l \,|\, \mbox{}}
                                             l=\textstyle{\mi{reduced}(\bigmult_{i=0}^n \langle l_i\rangle^{r_i})}\}\subseteq \mi{GLit}_{{\mc A}^\gu}^{{\mc L}\cup \tilde{\mbb{W}}^*}.
\end{alignat*}
Note that $\mi{ordtcons}(S)\subseteq \mbb{S}$,
$\mi{tcons}(\mi{ordtcons}(S))\subseteq \mi{tcons}(\mbb{S})$,
$\mi{tcons}(\mbb{S})\subseteq \mi{tcons}(\mi{ordtcons}(S))=\{\gz,\gu\}\cup \mi{tcons}(S)=\mi{tcons}(\mi{clo}^{\mc H}(S))$,
$\{\gz,\gu\}\subseteq \mi{tcons}(\mi{ordtcons}(S))=\mi{tcons}(\mbb{S})=\{\gz,\gu\}\cup \mi{tcons}(S)$,
${\mc A}^\gu=\mi{atoms}(\mbb{S})\cup \{\gu\}\cup (\mi{tcons}(\mbb{S})\cap \overline{C}_{\mc L})\cup \mi{qatoms}(\mbb{S})\subseteq {\mc A}$;
we have that $\mi{ordtcons}(S)\subseteq \mi{GOrdCl}_{\{\gz,\gu\}\cup (\mi{tcons}(S)\cap \overline{C}_{\mc L})}^{\mc L}$ is unit;
$\mi{tcons}(S)\subseteq \{\gz,\gu\}\cup \overline{C}_{\mc L}$,
$\mi{tcons}(S)=\mi{tcons}(S)\cap (\{\gz,\gu\}\cup \overline{C}_{\mc L})=(\mi{tcons}(S)\cap \{\gz,\gu\})\cup (\mi{tcons}(S)\cap \overline{C}_{\mc L})$,
$\mi{tcons}(\mbb{S})=\{\gz,\gu\}\cup \mi{tcons}(S)=\{\gz,\gu\}\cup (\mi{tcons}(S)\cap \{\gz,\gu\})\cup (\mi{tcons}(S)\cap \overline{C}_{\mc L})=
                     \{\gz,\gu\}\cup (\mi{tcons}(S)\cap \overline{C}_{\mc L})$,
$\mi{tcons}(\mbb{S})\cap \overline{C}_{\mc L}=(\{\gz,\gu\}\cup \mi{tcons}(S))\cap \overline{C}_{\mc L}=(\{\gz,\gu\}\cap \overline{C}_{\mc L})\cup (\mi{tcons}(S)\cap \overline{C}_{\mc L})=
                                              \mi{tcons}(S)\cap \overline{C}_{\mc L}$,
$\mi{ordtcons}(S)\subseteq \mi{GOrdCl}_{\mi{tcons}(\mbb{S})}^{\mc L}=\mi{GOrdCl}_{\{\gz,\gu\}\cup (\mi{tcons}(S)\cap \overline{C}_{\mc L})}^{\mc L}$,
$\langle \mi{ordtcons}(S)\rangle\subseteq \mi{GLit}_{\mi{tcons}(\mbb{S})}^{\mc L}$;
for all $\iota<\gamma$, 
$\varepsilon_{{\mc S}^*(\iota)}^\iota\diamond_{{\mc S}^*(\iota)}^\iota \upsilon_{{\mc S}^*(\iota)}^\iota\in \mbb{S}$,
$\varepsilon_{{\mc S}^*(\iota)}^\iota, \upsilon_{{\mc S}^*(\iota)}^\iota\in \{\gz,\gu\}\cup \mi{GConj}_{{\mc L}\cup \tilde{\mbb{W}}}$, $\diamond_{{\mc S}^*(\iota)}^\iota\in \{\geql,\gleq,\gle\}$,
$\mi{atoms}(\varepsilon_{{\mc S}^*(\iota)}^\iota), \mi{atoms}(\upsilon_{{\mc S}^*(\iota)}^\iota)\subseteq \mi{atoms}(\mbb{S})$,
$\mi{tcons}(\varepsilon_{{\mc S}^*(\iota)}^\iota), \mi{tcons}(\upsilon_{{\mc S}^*(\iota)}^\iota)\subseteq \mi{tcons}(\mbb{S})$,
$\mi{qatoms}(\varepsilon_{{\mc S}^*(\iota)}^\iota), \mi{qatoms}(\upsilon_{{\mc S}^*(\iota)}^\iota)\subseteq \mi{qatoms}(\mbb{S})$,
$\mi{atoms}(\varepsilon_{{\mc S}^*(\iota)}^\iota)\cup \mi{tcons}(\varepsilon_{{\mc S}^*(\iota)}^\iota)\cup \mi{qatoms}(\varepsilon_{{\mc S}^*(\iota)}^\iota),
 \mi{atoms}(\upsilon_{{\mc S}^*(\iota)}^\iota)\cup \mi{tcons}(\upsilon_{{\mc S}^*(\iota)}^\iota)\cup \mi{qatoms}(\upsilon_{{\mc S}^*(\iota)}^\iota)\subseteq 
 {\mc A}\subseteq \mi{GAtom}_{{\mc L}\cup \tilde{\mbb{W}}^*}\cup \{\gz,\gu\}\cup \overline{C}_{\mc L}\cup \mi{GQAtom}_{{\mc L}\cup \tilde{\mbb{W}}^*}$,
$\{\gz,\gu\}\subseteq \mi{tcons}(\mbb{S})\subseteq {\mc A}$,
$\varepsilon_{{\mc S}^*(\iota)}^\iota, \upsilon_{{\mc S}^*(\iota)}^\iota\in \{\gz,\gu\}\cup \mi{GConj}_{\mc A}^{{\mc L}\cup \tilde{\mbb{W}}^*}=
                                                                            (\{\gz,\gu\}\cap {\mc A})\cup \mi{GConj}_{\mc A}^{{\mc L}\cup \tilde{\mbb{W}}^*}$,
$\varepsilon_{{\mc S}^*(\iota)}^\iota\diamond_{{\mc S}^*(\iota)}^\iota \upsilon_{{\mc S}^*(\iota)}^\iota\in \mi{GOrdLit}_{\mc A}^{{\mc L}\cup \tilde{\mbb{W}}^*}$;
$\mbb{S}\subseteq \mi{GOrdCl}_{\mc A}^{{\mc L}\cup \tilde{\mbb{W}}^*}$ is unit;
$\langle \mbb{S}\rangle\subseteq \mi{GLit}_{\mc A}^{{\mc L}\cup \tilde{\mbb{W}}^*}$;
for all $\{l_0,\dots,l_n\}\subseteq \mbb{S}\subseteq \mi{GOrdCl}_{\mc A}^{{\mc L}\cup \tilde{\mbb{W}}^*}$ being guarded with respect to $\mbb{S}$,
$\langle l_0\rangle,\dots,\langle l_n\rangle\in \langle \mbb{S}\rangle\subseteq \mi{GLit}_{\mc A}^{{\mc L}\cup \tilde{\mbb{W}}^*}$, and
$r_0,\dots,r_n\in \mbb{Q}^+$,
$\{l_0,\dots,l_n\}\subseteq 
 \mi{GOrdLit}_{\mi{GAtom}_{{\mc L}\cup \tilde{\mbb{W}}^*}\cup \{\gu\}\cup \overline{C}_{\mc L}\cup \mi{GQAtom}_{{\mc L}\cup \tilde{\mbb{W}}^*}}^{{\mc L}\cup \tilde{\mbb{W}}^*}$;
for all $i\leq n$,
$\mi{atoms}(l_i)\cup \mi{tcons}(l_i)\cup \mi{qatoms}(l_i)\subseteq {\mc A}=\mi{atoms}(\mbb{S})\cup \mi{tcons}(\mbb{S})\cup \mi{qatoms}(\mbb{S})$,
$\mi{atoms}(l_i)\cup \mi{tcons}(l_i)\cup \mi{qatoms}(l_i)\subseteq \mi{GAtom}_{{\mc L}\cup \tilde{\mbb{W}}^*}\cup \{\gu\}\cup \overline{C}_{\mc L}\cup \mi{GQAtom}_{{\mc L}\cup \tilde{\mbb{W}}^*}$,
$\mi{atoms}(l_i)\subseteq \mi{atoms}(\mbb{S})$,
$\mi{tcons}(l_i)\subseteq \mi{tcons}(\mbb{S})$,
$\mi{tcons}(l_i)\subseteq \{\gu\}\cup \overline{C}_{\mc L}$,
$\mi{tcons}(l_i)\subseteq \mi{tcons}(\mbb{S})\cap (\{\gu\}\cup \overline{C}_{\mc L})=(\mi{tcons}(\mbb{S})\cap \{\gu\})\cup (\mi{tcons}(\mbb{S})\cap \overline{C}_{\mc L})=
                          \{\gu\}\cup (\mi{tcons}(\mbb{S})\cap \overline{C}_{\mc L})$,
$\mi{qatoms}(l_i)\subseteq \mi{qatoms}(\mbb{S})$,
$\mi{atoms}(l_i)\cup \mi{tcons}(l_i)\cup \mi{qatoms}(l_i)\subseteq {\mc A}^\gu$;
$\{l_0,\dots,l_n\}\subseteq \mi{GOrdLit}_{{\mc A}^\gu}^{{\mc L}\cup \tilde{\mbb{W}}^*}$,
$\langle l_0\rangle,\dots,\langle l_n\rangle\in \mi{GLit}_{{\mc A}^\gu}^{{\mc L}\cup \tilde{\mbb{W}}^*}$,
$\mi{reduced}(\bigmult_{i=0}^n \langle l_i\rangle^{r_i})\in \mi{GLit}_{{\mc A}^\gu}^{{\mc L}\cup \tilde{\mbb{W}}^*}$,
${\mf A}^*\models \mbb{S}$,
${\mf A}^*\models \{l_0,\dots,l_n\}\subseteq \mbb{S}$,
${\mf A}^*\models \langle l_0\rangle,\dots,\langle l_n\rangle$,
${\mf A}^*\models \mi{reduced}(\bigmult_{i=0}^n \langle l_i\rangle^{r_i})$;
$\mi{clo}\subseteq \mi{GLit}_{{\mc A}^\gu}^{{\mc L}\cup \tilde{\mbb{W}}^*}$,
${\mf A}^*\models \mi{clo}$;
for all $i<i'\leq n$, $l_i\neq l_{i'}$ and $\langle l_i\rangle\neq \langle l_{i'}\rangle$;
for $\varepsilon_1, \varepsilon_2\in \{\gz,\gu\}\cup \mi{GConj}_{{\mc L}\cup \tilde{\mbb{W}}^*}$ and $\diamond\in \{\geql,\gleq,\gle\}$,
$\varepsilon_1, \varepsilon_2\in \{\gz,\gu\}\cup \mi{GConj}_{\mc A}^{{\mc L}\cup \tilde{\mbb{W}}^*}=(\{\gz,\gu\}\cap {\mc A})\cup \mi{GConj}_{\mc A}^{{\mc L}\cup \tilde{\mbb{W}}^*}$
if and only if 
$\varepsilon_1\diamond \varepsilon_2\in \mi{GLit}_{\mc A}^{{\mc L}\cup \tilde{\mbb{W}}^*}\ (\mi{GOrdLit}_{\mc A}^{{\mc L}\cup \tilde{\mbb{W}}^*})$.

We have that $\mbb{S}$ is countable.
Then $\mi{atoms}(\mbb{S})\cup \mi{qatoms}(\mbb{S})$ is countable, and
there exist $\xi\leq \omega$ and a sequence $\delta : \xi\longrightarrow \mi{atoms}(\mbb{S})\cup \mi{qatoms}(\mbb{S})$ of $\mi{atoms}(\mbb{S})\cup \mi{qatoms}(\mbb{S})\subseteq {\mc A}$.
Let $\mi{tcons}(\mbb{S})\subseteq X\subseteq {\mc A}$.
A partial valuation ${\mc V}$ is a mapping ${\mc V} : X\longrightarrow [0,1]$ such that 
${\mc V}(\gz)=0$, ${\mc V}(\gu)=1$, for all $c\in \mi{tcons}(\mbb{S})\cap \overline{C}_{\mc L}$, ${\mc V}(c)=\underline{c}\in C_{\mc L}\subseteq (0,1)$.
We denote $\mi{dom}({\mc V})=X$, $\mi{tcons}(\mbb{S})\subseteq \mi{dom}({\mc V})\subseteq {\mc A}$.
We define a partial valuation ${\mc V}_\alpha$ by recursion on $\alpha\leq \xi\leq \omega$ satisfying $\alpha<\omega$, as follows:
\footnote{For a partial valuation ${\mc V}$, the truth value $\|\varepsilon\|^{\mc V}\in [0,1]$ of $\varepsilon\in \{\gz,\gu\}\cup \mi{GConj}_{\mc A}^{{\mc L}\cup \tilde{\mbb{W}}^*}$ in ${\mc V}$ is 
          defined analogously as with an interpretation.}
\footnote{For $c\in [0,1]$ and $r\geq 1$, $c^{\frac{1}{r}}\in [0,1]$ denotes the unique real $r$th root of $c$ in $[0,1]$.}
\footnote{Note that $\bigfvee \emptyset=0$ and $\bigfwedge \emptyset=1$.}
\begin{alignat*}{2}
& {\mc V}_0      & &= \{(\gz,0),(\gu,1)\}\cup \{(c,\underline{c}) \,|\, c\in \mi{tcons}(\mbb{S})\cap \overline{C}_{\mc L}\}; \\[1mm]
& {\mc V}_\alpha & &= {\mc V}_{\alpha-1}\cup \{(\delta(\alpha-1),\sigma_{\alpha-1})\} \quad (1\leq \alpha\leq \xi\leq \omega\ \text{\it is a successor ordinal}), \\[1mm]
& & &                
\begin{alignedat}{2}
& \hphantom{\mbb{DE}_{\alpha-1}} & & \\[-\baselineskip]
& \mbb{E}_{\alpha-1}             & &= \left\{\left(\|\varepsilon\|^{{\mc V}_{\alpha-1}}\right)^{\frac{1}{r}}\ \begin{array}{c} \bigsetver \end{array}\ 
                                             \begin{array}{l}
                                             \delta(\alpha-1)^r\geql \varepsilon\in \langle \mbb{S}\rangle\cup \mi{clo}, \\
                                             r\in \mbb{Q}^+, 
                                             \varepsilon\in \{\gz,\gu\}\cup \mi{GConj}_{\mc A}^{{\mc L}\cup \tilde{\mbb{W}}^*}, \\
                                             \mi{atoms}(\varepsilon)\cup \mi{qatoms}(\varepsilon)\subseteq \mi{dom}({\mc V}_{\alpha-1})
                                             \end{array}\right\}, \\[1mm]
& \mbb{DE}_{\alpha-1}            & &= \left\{\left(\|\varepsilon\|^{{\mc V}_{\alpha-1}}\right)^{\frac{1}{r}}\ \begin{array}{c} \bigsetver \end{array}\ 
                                             \begin{array}{l}
                                             \varepsilon\gleq \delta(\alpha-1)^r\in \mi{clo}, \\
                                             \varepsilon\in \{\gu\}\cup \mi{GConj}_{\mc A}^{{\mc L}\cup \tilde{\mbb{W}}^*}, \\
                                             \mi{atoms}(\varepsilon)\cup \mi{qatoms}(\varepsilon)\subseteq \mi{dom}({\mc V}_{\alpha-1}), 
                                             r\in \mbb{Q}^+
                                             \end{array}\right\}, \\[1mm]
& \mbb{D}_{\alpha-1}             & &= \left\{\left(\|\varepsilon\|^{{\mc V}_{\alpha-1}}\right)^{\frac{1}{r}}\ \begin{array}{c} \bigsetver \end{array}\ 
                                             \begin{array}{l}
                                             \varepsilon\gle \delta(\alpha-1)^r\in \langle \mbb{S}\rangle\cup \mi{clo}, \\
                                             \varepsilon\in \{\gz\}\cup \mi{GConj}_{\mc A}^{{\mc L}\cup \tilde{\mbb{W}}^*}, \\
                                             \mi{atoms}(\varepsilon)\cup \mi{qatoms}(\varepsilon)\subseteq \mi{dom}({\mc V}_{\alpha-1}), 
                                             r\in \mbb{Q}^+
                                             \end{array}\right\}, \\[1mm]
& \mbb{UE}_{\alpha-1}            & &= \left\{\left(\|\varepsilon\|^{{\mc V}_{\alpha-1}}\right)^{\frac{1}{r}}\ \begin{array}{c} \bigsetver \end{array}\ 
                                             \begin{array}{l}
                                             \delta(\alpha-1)^r\gleq \varepsilon\in \mi{clo}, \\
                                             r\in \mbb{Q}^+,
                                             \varepsilon\in \mi{GConj}_{\mc A}^{{\mc L}\cup \tilde{\mbb{W}}^*}, \\
                                             \mi{atoms}(\varepsilon)\cup \mi{qatoms}(\varepsilon)\subseteq \mi{dom}({\mc V}_{\alpha-1})
                                             \end{array}\right\}, \\[1mm]
& \mbb{U}_{\alpha-1}             & &= \left\{\left(\|\varepsilon\|^{{\mc V}_{\alpha-1}}\right)^{\frac{1}{r}}\ \begin{array}{c} \bigsetver \end{array}\ 
                                             \begin{array}{l}
                                             \delta(\alpha-1)^r\gle \varepsilon\in \mi{clo}, \\
                                             r\in \mbb{Q}^+,
                                             \varepsilon\in \{\gu\}\cup \mi{GConj}_{\mc A}^{{\mc L}\cup \tilde{\mbb{W}}^*}, \\
                                             \mi{atoms}(\varepsilon)\cup \mi{qatoms}(\varepsilon)\subseteq \mi{dom}({\mc V}_{\alpha-1})
                                             \end{array}\right\}; \\[1mm]
& \sigma_{\alpha-1}              & &= \left\{\begin{array}{ll}
                                             \dfrac{\mi{max}(\bigfvee \mbb{DE}_{\alpha-1},\bigfvee \mbb{D}_{\alpha-1})+\mi{min}(\bigfwedge \mbb{UE}_{\alpha-1},\bigfwedge \mbb{U}_{\alpha-1})}{2} 
                                                                         &\ \ \text{\it if}\ \mbb{E}_{\alpha-1}=\emptyset, \\[1mm]
                                             \bigfvee \mbb{E}_{\alpha-1} &\ \ \text{\it if}\ \mbb{E}_{\alpha-1}\neq \emptyset.
                                             \end{array}
                                      \right. 
\end{alignedat} 
\end{alignat*}
Note that for all $1\leq \alpha\leq \xi\leq \omega$ satisfying $\alpha<\omega$, $\alpha$ is a successor ordinal and $\alpha-1<\alpha\leq \xi\leq \omega$;
for all $\varepsilon\in \{\gu\}\cup \mi{GConj}_{{\mc A}^\gu}^{{\mc L}\cup \tilde{\mbb{W}}^*}$,
$\mi{atoms}(\varepsilon)\cup \mi{tcons}(\varepsilon)\cup \mi{qatoms}(\varepsilon)\subseteq {\mc A}^\gu=\mi{atoms}(\mbb{S})\cup \{\gu\}\cup (\mi{tcons}(\mbb{S})\cap \overline{C}_{\mc L})\cup \mi{qatoms}(\mbb{S})$,
$\{\gz,\gu\}\subseteq \mi{tcons}(\mbb{S})$,
$\mi{tcons}(\varepsilon)\subseteq \{\gu\}\cup (\mi{tcons}(\mbb{S})\cap \overline{C}_{\mc L})\subseteq \mi{tcons}(\mbb{S})\subseteq \mi{dom}({\mc V}_{\alpha-1})$;
for all $\varepsilon\in \{\gz,\gu\}\cup \mi{GConj}_{\mc A}^{{\mc L}\cup \tilde{\mbb{W}}^*}$,
either $\varepsilon\in \{\gz,\gu\}\subseteq \mi{tcons}(\mbb{S})\subseteq {\mc A}$, 
or $\varepsilon\in \mi{GConj}_{\mc A}^{{\mc L}\cup \tilde{\mbb{W}}^*}$,
$\mi{atoms}(\varepsilon)\cup \mi{tcons}(\varepsilon)\cup \mi{qatoms}(\varepsilon)\subseteq {\mc A}=\mi{atoms}(\mbb{S})\cup \mi{tcons}(\mbb{S})\cup \mi{qatoms}(\mbb{S})$,
$\mi{tcons}(\varepsilon)\subseteq \mi{tcons}(\mbb{S})$;
$\mi{atoms}(\varepsilon)\cup \mi{tcons}(\varepsilon)\cup \mi{qatoms}(\varepsilon)\subseteq {\mc A}$,
$\mi{tcons}(\varepsilon)\subseteq \mi{tcons}(\mbb{S})\subseteq \mi{dom}({\mc V}_{\alpha-1})$.

We are now in a position to define an Infinitary Consistency Condition ${\mc ICC}(\alpha)$ for every $1\leq \alpha\leq \xi\leq \omega$ satisfying $\alpha<\omega$, as follows:
${\mc ICC}(\alpha)$ holds iff $\mbb{E}_{\alpha-1}\neq \emptyset$; or
there does not exist $\varepsilon_1\gle (\varepsilon_2\mult \delta(\alpha-1)^r)\in \langle \mbb{S}\rangle\cup \mi{clo}$,
$\varepsilon_1\in \{\gz\}\cup \mi{GConj}_{\mc A}^{{\mc L}\cup \tilde{\mbb{W}}^*}$, 
$\varepsilon_2\in \{\gu\}\cup \mi{GConj}_{\mc A}^{{\mc L}\cup \tilde{\mbb{W}}^*}$,
$\mi{atoms}(\varepsilon_i)\cup \mi{qatoms}(\varepsilon_i)\subseteq \mi{dom}({\mc V}_{\alpha-1})$, 
$\|\varepsilon_1\|^{{\mc V}_{\alpha-1}}<\|\varepsilon_2\|^{{\mc V}_{\alpha-1}}$,
$r\in \mbb{Q}^+$, satisfying
$\bigfvee \mbb{D}_{\alpha-1}=\mi{min}(\bigfwedge \mbb{UE}_{\alpha-1},\bigfwedge \mbb{U}_{\alpha-1})=\left(\frac{\|\varepsilon_1\|^{{\mc V}_{\alpha-1}}}
                                                                                                               {\|\varepsilon_2\|^{{\mc V}_{\alpha-1}}}\right)^{\frac{1}{r}}$, and
there does not exist $(\varepsilon_1\mult \delta(\alpha-1)^r)\gle \varepsilon_2\in \mi{clo}$, 
$\varepsilon_i\in \{\gu\}\cup \mi{GConj}_{\mc A}^{{\mc L}\cup \tilde{\mbb{W}}^*}$, 
$\mi{atoms}(\varepsilon_i)\cup \mi{qatoms}(\varepsilon_i)\subseteq \mi{dom}({\mc V}_{\alpha-1})$, 
$0<\|\varepsilon_2\|^{{\mc V}_{\alpha-1}}\leq \|\varepsilon_1\|^{{\mc V}_{\alpha-1}}$,
$r\in \mbb{Q}^+$, satisfying
$\mi{max}(\bigfvee \mbb{DE}_{\alpha-1},\bigfvee \mbb{D}_{\alpha-1})=\bigfwedge \mbb{U}_{\alpha-1}=\left(\frac{\|\varepsilon_2\|^{{\mc V}_{\alpha-1}}}
                                                                                                             {\|\varepsilon_1\|^{{\mc V}_{\alpha-1}}}\right)^{\frac{1}{r}}$.

\begin{theorem}[Refutational Soundness and Completeness]
\label{T3}
Let ${\mc L}$ contain at least one constant symbol and $S\subseteq \mi{OrdCl}_{\mc L}$.
\begin{enumerate}[\rm (i)]
\item
If $\square\in \mi{clo}^{\mc H}(S)$, then $S$ is unsatisfiable;
\item
if there exists ${\mc S}^*\in {\mc S}\mi{el}(\{\{j \,|\, j\leq m_\iota\}_\iota \,|\, \iota<\gamma\})$ such that
there does not exist a contradiction of $\mbb{S}=\{\varepsilon_{{\mc S}^*(\iota)}^\iota\diamond_{{\mc S}^*(\iota)}^\iota \upsilon_{{\mc S}^*(\iota)}^\iota \,|\, \varepsilon_{{\mc S}^*(\iota)}^\iota, \upsilon_{{\mc S}^*(\iota)}^\iota\in \{\gz,\gu\}\cup \mi{GConj}_{{\mc L}\cup \tilde{\mbb{W}}},
                                                                                                                                                                 \diamond_{{\mc S}^*(\iota)}^\iota\in \{\geql,\gleq,\gle\}, \iota<\gamma\}\subseteq \mi{GOrdCl}_{{\mc L}\cup \tilde{\mbb{W}}}$, and
for all $1\leq \alpha\leq \xi\leq \omega$ satisfying $\alpha<\omega$, ${\mc ICC}(\alpha)$ holds,
then there exists an interpretation ${\mf M}$ of ${\mc L}\cup \tilde{\mbb{W}}$ defined by recursion in $\omega$ steps using the partial valuations ${\mc V}_\alpha$, 
$\alpha\leq \xi\leq \omega$ satisfying $\alpha<\omega$, such that ${\mf M}|_{\mc L}$ is a model of $S$ of ${\mc L}$;
\item
if $S$ is satisfiable, then there exists an interpretation ${\mf M}$ of ${\mc L}\cup \tilde{\mbb{W}}$ defined by recursion in $\omega$ steps using the partial valuations ${\mc V}_\alpha$, 
$\alpha\leq \xi\leq \omega$ satisfying $\alpha<\omega$, such that ${\mf M}|_{\mc L}$ is a model of $S$ of ${\mc L}$.
\item
if $S$ is unsatisfiable, and for all ${\mc S}\in {\mc S}\mi{el}(\{\{j \,|\, j\leq m_\iota\}_\iota \,|\, \iota<\gamma\})$, 
$\mbb{S}=\{\varepsilon_{{\mc S}(\iota)}^\iota\diamond_{{\mc S}(\iota)}^\iota \upsilon_{{\mc S}(\iota)}^\iota \,|\, \varepsilon_{{\mc S}(\iota)}^\iota, \upsilon_{{\mc S}(\iota)}^\iota\in \{\gz,\gu\}\cup \mi{GConj}_{{\mc L}\cup \tilde{\mbb{W}}},
                                                                                                                   \diamond_{{\mc S}(\iota)}^\iota\in \{\geql,\gleq,\gle\}, \iota<\gamma\}\subseteq \mi{GOrdCl}_{{\mc L}\cup \tilde{\mbb{W}}}$
without the existence of a contradiction, and
$1\leq \alpha\leq \xi\leq \omega$ such that $\alpha<\omega$, ${\mc ICC}(\alpha)$ holds, then $\square\in \mi{clo}^{\mc H}(S)$.
\end{enumerate}
\end{theorem}

\begin{proof}
Let ${\mf A}$ be a model of $S$ of ${\mc L}$. 
Then there exists an expansion 
${\mf A}^*=\big({\mc U}_{{\mf A}^*},\{f^{{\mf A}^*} \,|\, f\in \mi{Func}_{{\mc L}\cup \tilde{\mbb{W}}}\},\{p^{{\mf A}^*} \,|\, p\in \mi{Pred}_{{\mc L}\cup \tilde{\mbb{W}}}\}\big)$ of ${\mf A}$ to ${\mc L}\cup \tilde{\mbb{W}}$ satisfying 
for all $C\in \mi{clo}^{\mc H}(S)\subseteq \mi{GOrdCl}_{{\mc L}\cup \tilde{\mbb{W}}}$ that ${\mf A}^*\models C$;
the proof is by complete induction on the length of a deduction of $C$ from $S$ by order hyperresolution;
${\mf A}^*$ is a model of $\mi{clo}^{\mc H}(S)$ of ${\mc L}\cup \tilde{\mbb{W}}$.

Let $\square\in \mi{clo}^{\mc H}(S)$.
We proceed by contradiction.
Let $S$ be satisfiable.
Then there exist a model ${\mf A}$ of $S$ of ${\mc L}$ and an expansion ${\mf A}^*$ of ${\mf A}$ to ${\mc L}\cup \tilde{\mbb{W}}$ satisfying that
${\mf A}^*$ is a model of $\mi{clo}^{\mc H}(S)$ of ${\mc L}\cup \tilde{\mbb{W}}$;
${\mf A}^*\models \square\in \mi{clo}^{\mc H}(S)$, which is a contradiction;
$S$ is unsatisfiable;
(i) holds.

Let $\square\not\in \mi{clo}^{\mc H}(S)=
                    \{\bigvee_{j=0}^{m_\iota} \varepsilon_j^\iota\diamond_j^\iota \upsilon_j^\iota \,|\, \varepsilon_j^\iota, \upsilon_j^\iota\in \{\gz,\gu\}\cup \mi{GConj}_{{\mc L}\cup \tilde{\mbb{W}}},
                                                                                                         \diamond_j^\iota\in \{\geql,\gleq,\gle\}, \iota<\gamma\}\subseteq \mi{GOrdCl}_{{\mc L}\cup \tilde{\mbb{W}}}$,
$1\leq \gamma\leq \omega$.
Then, by Lemma \ref{le8}, there exists ${\mc S}^*\in {\mc S}\mi{el}(\{\{j \,|\, j\leq m_\iota\}_\iota \,|\, \iota<\gamma\})$ satisfying that 
there does not exist a contradiction of $\mbb{S}=\{\varepsilon_{{\mc S}^*(\iota)}^\iota\diamond_{{\mc S}^*(\iota)}^\iota \upsilon_{{\mc S}^*(\iota)}^\iota \,|\, \varepsilon_{{\mc S}^*(\iota)}^\iota, \upsilon_{{\mc S}^*(\iota)}^\iota\in \{\gz,\gu\}\cup \mi{GConj}_{{\mc L}\cup \tilde{\mbb{W}}},
                                                                                                                                                                 \diamond_{{\mc S}^*(\iota)}^\iota\in \{\geql,\gleq,\gle\}, \iota<\gamma\}\subseteq \mi{GOrdCl}_{{\mc L}\cup \tilde{\mbb{W}}}$.
We have that ${\mc L}$ contains at least one constant symbol.
Hence, there exists $\mi{cn}^*\in \mi{Func}_{\mc L}$, $\mi{ar}_{\mc L}(\mi{cn}^*)=0$.

Let $r, r'\in \mbb{Q}^+$, $s\in \mbb{Q}_0^+$, 
$a\in \mi{GAtom}_{{\mc L}\cup \tilde{\mbb{W}}^*}\cup \overline{C}_{\mc L}\cup \mi{GQAtom}_{{\mc L}\cup \tilde{\mbb{W}}^*}$,
$\varepsilon, \varepsilon_1, \varepsilon_1', \varepsilon_2, \varepsilon_2'\in \{\gu\}\cup \mi{GConj}_{{\mc A}^\gu}^{{\mc L}\cup \tilde{\mbb{W}}^*}$, 
$\diamond, \diamond^\#\in \{\geql,\gleq,\gle\}$, 
${\mc I}$ be an interpretation of ${\mc L}\cup \tilde{\mbb{W}}^*$. 
The following properties hold:
\begin{alignat}{1}
\label{eq7a}
& \mi{atoms}(\mi{reduced}^-(\varepsilon_1\diamond \varepsilon_2))\cup (\mi{tcons}(\mi{reduced}^-(\varepsilon_1\diamond \varepsilon_2))\cap \overline{C}_{\mc L})\cup \\
\notag
& \quad \mi{qatoms}(\mi{reduced}^-(\varepsilon_1\diamond \varepsilon_2))\subseteq \\
\notag
& \mi{atoms}(\varepsilon_1)\cup (\mi{tcons}(\varepsilon_1)\cap \overline{C}_{\mc L})\cup \mi{qatoms}(\varepsilon_1); \\[1mm]
\label{eq7aaa}
& \text{if}\ \varepsilon_1\sqsubseteq \varepsilon_2,\ \text{then}\ \|\varepsilon_2\|^{\mc I}\leq \|\varepsilon_1\|^{\mc I}; \\[1mm]
\label{eq7b}
& \mi{atoms}(\mi{reduced}^+(\varepsilon_1\diamond \varepsilon_2))\cup (\mi{tcons}(\mi{reduced}^+(\varepsilon_1\diamond \varepsilon_2))\cap \overline{C}_{\mc L})\cup \\
\notag
& \quad \mi{qatoms}(\mi{reduced}^+(\varepsilon_1\diamond \varepsilon_2))\subseteq \\
\notag
& \mi{atoms}(\varepsilon_2)\cup (\mi{tcons}(\varepsilon_2)\cap \overline{C}_{\mc L})\cup \mi{qatoms}(\varepsilon_2); \\[1mm]
\label{eq7g}
& \mi{atoms}(\mi{reduced}(\varepsilon_1\diamond \varepsilon_2))\cup (\mi{tcons}(\mi{reduced}(\varepsilon_1\diamond \varepsilon_2))\cap \overline{C}_{\mc L})\cup \\
\notag
& \quad \mi{qatoms}(\mi{reduced}(\varepsilon_1\diamond \varepsilon_2))\subseteq \\
\notag
& \mi{atoms}(\varepsilon_1\diamond \varepsilon_2)\cup (\mi{tcons}(\varepsilon_1\diamond \varepsilon_2)\cap \overline{C}_{\mc L})\cup \mi{qatoms}(\varepsilon_1\diamond \varepsilon_2); \\[1mm]
\label{eq7gg}
& \text{if}\ \mi{reduced}(\varepsilon_1\diamond \varepsilon_2)=\varepsilon_1'\diamond \varepsilon_2', \\
\notag
& \quad \text{then}\ (\mi{atoms}(\varepsilon_1')\cup (\mi{tcons}(\varepsilon_1')\cap \overline{C}_{\mc L})\cup \mi{qatoms}(\varepsilon_1'))\cap \\
\notag
& \quad \phantom{\text{then}\ \mbox{}} \quad
                     (\mi{atoms}(\varepsilon_2')\cup (\mi{tcons}(\varepsilon_2')\cap \overline{C}_{\mc L})\cup \mi{qatoms}(\varepsilon_2'))=\emptyset; \\[1mm]
\label{eq7ggg}
& \text{if}\ (\mi{atoms}(\varepsilon_1)\cup (\mi{tcons}(\varepsilon_1)\cap \overline{C}_{\mc L})\cup \mi{qatoms}(\varepsilon_1))\cap \\
\notag
& \phantom{\text{if}\ \mbox{}} \quad
             (\mi{atoms}(\varepsilon_2)\cup (\mi{tcons}(\varepsilon_2)\cap \overline{C}_{\mc L})\cup \mi{qatoms}(\varepsilon_2))=\emptyset, \\
\notag
& \quad \text{then}\ \mi{reduced}(\varepsilon_1\diamond \varepsilon_2)=\varepsilon_1\diamond \varepsilon_2; \\[1mm]
\label{eq7h}
& \mi{reduced}((\varepsilon_1\mult \varepsilon)\diamond (\varepsilon_2\mult \varepsilon))=\mi{reduced}(\varepsilon_1\diamond \varepsilon_2); \\[1mm]
\label{eq7i}
& \varepsilon_1\diamond \varepsilon_2=(\mi{reduced}^-(\varepsilon_1\diamond \varepsilon_2)\mult \varepsilon')\diamond (\mi{reduced}^+(\varepsilon_1\diamond \varepsilon_2)\mult \varepsilon'), \\
\notag
& \varepsilon'\in \{\gu\}\cup \mi{GConj}_{{\mc A}^\gu}^{{\mc L}\cup \tilde{\mbb{W}}^*}; \\[1mm]
\label{eq7ii}
& \text{if}\ \|\mi{reduced}^-(\varepsilon_1\diamond \varepsilon_2)\|^{\mc I}=\|\mi{reduced}^+(\varepsilon_1\diamond \varepsilon_2)\|^{\mc I},\
  \text{then}\ \|\varepsilon_1\|^{\mc I}=\|\varepsilon_2\|^{\mc I}; \\
\label{eq7iii}
& \text{if}\ \|\mi{reduced}^-(\varepsilon_1\diamond \varepsilon_2)\|^{\mc I}\leq \|\mi{reduced}^+(\varepsilon_1\diamond \varepsilon_2)\|^{\mc I},\
  \text{then}\ \|\varepsilon_1\|^{\mc I}\leq \|\varepsilon_2\|^{\mc I}; \\[1mm]
\label{eq7iiii}
& \text{if}\ \|\varepsilon_1\|^{\mc I}\in (0,1]\ \text{or}\ \|\varepsilon_2\|^{\mc I}\in (0,1],\ \text{and} \\ 
\notag
& \phantom{\text{if}\ \mbox{}}
             \|\mi{reduced}^-(\varepsilon_1\diamond \varepsilon_2)\|^{\mc I}<\|\mi{reduced}^+(\varepsilon_1\diamond \varepsilon_2)\|^{\mc I}, \\
\notag
& \quad \text{then}\ \|\varepsilon_1\|^{\mc I}<\|\varepsilon_2\|^{\mc I}; \\[1mm]
\label{eq7j}
& \mi{reduced}(\mi{reduced}(\varepsilon_1\diamond \varepsilon_2))=\mi{reduced}(\varepsilon_1\diamond \varepsilon_2); \\
\label{eq7k}
& \mi{reduced}(\mi{reduced}(\varepsilon_1\diamond \varepsilon_2)\mult (\varepsilon_1'\diamond^\# \varepsilon_2'))=
  \mi{reduced}((\varepsilon_1\diamond \varepsilon_2)\mult (\varepsilon_1'\diamond^\# \varepsilon_2')).
\end{alignat}
The proof is straightforward by definition;
for every partial valuation ${\mc V}$, the properties (\ref{eq7ii})--(\ref{eq7iiii}) still hold.

The following properties hold as well:
\begin{alignat}{1}
\label{eq8az}
& \text{for all}\ a\in \mi{atoms}(\mbb{S})\cup \mi{qatoms}(\mbb{S}),\ \text{either}\ a\geql \gz\in \mbb{S}\ \text{or}\ \gz\gle a\in \mbb{S}; \\
\label{eq8aaaaz}
& \text{for all}\ a\in \mi{atoms}(\mbb{S})\cup \mi{qatoms}(\mbb{S}),\ a\gleq \gu\in \mbb{S}; \\
\label{eq8a}
& \gu, l\not\in \mi{clo}, l\in \mi{GLit}_{\mc A}^{{\mc L}\cup \tilde{\mbb{W}}^*}\ \text{is a contradiction}; \\
\label{eq8aa}
& \langle \mi{ordtcons}(S)\rangle\cap \mi{GLit}_{\{\gu\}\cup (\mi{tcons}(S)\cap \overline{C}_{\mc L})}^{\mc L}\subseteq \mi{clo}; \\[1mm]
\label{eq8aaa}
& \text{if}\ \varepsilon_1\diamond \varepsilon_2\in \mi{clo},\ 
  \text{then}\ (\mi{atoms}(\varepsilon_1)\cup (\mi{tcons}(\varepsilon_1)\cap \overline{C}_{\mc L})\cup \mi{qatoms}(\varepsilon_1))\cap \\
\notag
& \phantom{\text{if}\ \varepsilon_1\diamond \varepsilon_2\in \mi{clo},\ \text{then}\ \mbox{}} \quad
               (\mi{atoms}(\varepsilon_2)\cup (\mi{tcons}(\varepsilon_2)\cap \overline{C}_{\mc L})\cup \mi{qatoms}(\varepsilon_2))=\emptyset; \\[1mm]
\label{eq8b}
& \text{if}\ \varepsilon_1\geql \varepsilon_2\in \mi{clo},\ \text{then}\ \varepsilon_2\geql \varepsilon_1\in \mi{clo}; \\
\label{eq8c}  
& \text{if}\ \varepsilon_1\diamond \varepsilon_2, \varepsilon_1'\diamond^\# \varepsilon_2'\in \mi{clo},\
  \text{then}\ \mi{reduced}((\varepsilon_1\diamond \varepsilon_2)\mult (\varepsilon_1'\diamond^\# \varepsilon_2'))\in \mi{clo}; \\
\label{eq8d}  
& \text{if}\ \varepsilon_1\diamond \varepsilon_2\in \mi{clo},\ \text{then}\ (\varepsilon_1\diamond \varepsilon_2)^r\in \mi{clo}.
\end{alignat}
The proof is straightforward by definition; 
(\ref{eq8a}) is an immediate consequence of the property that there does not exist a contradiction of $\mbb{S}$, cf. Appendix, Subsections \ref{S7.17} and \ref{S7.18}.

\begin{alignat}{1}
\label{eq8f}
& \begin{minipage}[t]{\linewidth-15mm}
  Let, for all $1\leq \alpha\leq \xi\leq \omega$ satisfying $\alpha<\omega$, ${\mc ICC}(\alpha)$ hold.
  For all $\alpha\leq \xi\leq \omega$ satisfying $\alpha<\omega$,
  \begin{enumerate}[\rm (a)]
  \item
  ${\mc V}_\alpha$ is a partial valuation ${\mc V}_\alpha : \mi{tcons}(\mbb{S})\cup \delta[\alpha]\longrightarrow [0,1]$, 
  $\mi{dom}({\mc V}_\alpha)=\mi{tcons}(\mbb{S})\cup \delta[\alpha]\subseteq {\mc A}$;
  \item
  for all $\beta\leq \alpha$, ${\mc V}_\beta\subseteq {\mc V}_\alpha$;
  \item[]
  for all $\varepsilon_1, \varepsilon_2\in \{\gu\}\cup \mi{GConj}_{{\mc A}^\gu}^{{\mc L}\cup \tilde{\mbb{W}}^*}$ satisfying 
  $\mi{atoms}(\varepsilon_1)\cup \mi{qatoms}(\varepsilon_1), \mi{atoms}(\varepsilon_2)\cup \mi{qatoms}(\varepsilon_2)\subseteq \mi{dom}({\mc V}_\alpha)$,
  \begin{enumerate}[\rm (c)]
  \item[\rm (c)]
  if $\varepsilon_1\geql \varepsilon_2\in \mi{clo}$, then $\|\varepsilon_1\|^{{\mc V}_\alpha}=\|\varepsilon_2\|^{{\mc V}_\alpha}$;
  \item[\rm (d)]
  if $\varepsilon_1\gleq \varepsilon_2\in \mi{clo}$, then $\|\varepsilon_1\|^{{\mc V}_\alpha}\leq \|\varepsilon_2\|^{{\mc V}_\alpha}$;
  \item[\rm (e)]
  if $\varepsilon_1\gle \varepsilon_2\in \mi{clo}$, then $\|\varepsilon_1\|^{{\mc V}_\alpha}<\|\varepsilon_2\|^{{\mc V}_\alpha}$;
  \end{enumerate}
  \item[]
  for all $a\in \delta[\alpha]\subseteq \mi{dom}({\mc V}_\alpha)$,
  \begin{enumerate}[\rm (f)]
  \item[\rm (f)]
  if $a\geql \gz\in \langle \mbb{S}\rangle$, then ${\mc V}_\alpha(a)=0$;
  \item[\rm (g)]
  if $\gz\gle a\in \langle \mbb{S}\rangle$, then ${\mc V}_\alpha(a)\in (0,1]$. 
  \end{enumerate}
  \end{enumerate}
  \end{minipage}
\end{alignat}

\begin{proof}
We proceed by induction on $\alpha\leq \xi\leq \omega$ satisfying $\alpha<\omega$.

Case 1 (the base case):
$\alpha=0$.
Straightforward, cf. Appendix, Subsection \ref{S7.8}.

Case 2 (the induction case):
$1\leq \alpha\leq \xi\leq \omega$ is a successor ordinal.
Then $\alpha-1<\alpha\leq \xi\leq \omega$ and $\alpha<\omega$. 
At first, we list some auxiliary statements:
\begin{alignat}{1}
\label{eq8g}
& \begin{minipage}[t]{\linewidth-15mm}
  If $\mbb{E}_{\alpha-1}\neq \emptyset$, then there exists $\delta(\alpha-1)^{r^*}\geql \varepsilon^*\in \langle \mbb{S}\rangle\cup \mi{clo}$, 
  $r^*\in \mbb{Q}^+$, $\varepsilon^*\in \{\gz,\gu\}\cup \mi{GConj}_{\mc A}^{{\mc L}\cup \tilde{\mbb{W}}^*}$,
  $\mi{atoms}(\varepsilon^*)\cup \mi{qatoms}(\varepsilon^*)\subseteq \mi{dom}({\mc V}_{\alpha-1})$, such that
  $\sigma_{\alpha-1}=\left(\|\varepsilon^*\|^{{\mc V}_{\alpha-1}}\right)^{\frac{1}{r^*}}\in [0,1]$.
  \begin{enumerate}[\rm (a)]
  \item
  $\mbb{E}_{\alpha-1}$ is a singleton;
  \item
  if there exist $\{l_0^*,\dots,l_{n^*}^*\}\subseteq \mbb{S}$ being guarded with respect to $\mbb{S}$,
  $\langle l_0^*\rangle,\dots,\langle l_{n^*}^*\rangle\in \langle \mbb{S}\rangle$, $r_0^*,\dots,r_{n^*}^*\in \mbb{Q}^+$ satisfying 
  $\delta(\alpha-1)^{r^*}\geql \varepsilon^*=\mi{reduced}(\bigmult_{i=0}^{n^*} \langle l_i^*\rangle^{r_i^*})\in \mi{clo}$,
  then $\sigma_{\alpha-1}=\left(\|\varepsilon^*\|^{{\mc V}_{\alpha-1}}\right)^{\frac{1}{r^*}}\in (0,1]$;
  \item
  if $\delta(\alpha-1)^{r^*}\geql \varepsilon^*\in \langle \mbb{S}\rangle-\mi{clo}$,
  then $\sigma_{\alpha-1}=\left(\|\varepsilon^*\|^{{\mc V}_{\alpha-1}}\right)^{\frac{1}{r^*}}=0$.
  \end{enumerate}
  \end{minipage}
\end{alignat}   
The proof is straightforward, using (\ref{eq7a})--(\ref{eq7k}) and (\ref{eq8az})--(\ref{eq8d}), cf. Appendix, Subsection \ref{S7.9}.

\begin{alignat}{1}
\label{eq8jj}
& \begin{minipage}[t]{\linewidth-15mm}
  \begin{enumerate}[\rm (a)]
  \item
  $\mbb{DE}_{\alpha-1}, \mbb{UE}_{\alpha-1}, \mbb{U}_{\alpha-1}\subseteq (0,1]$,
  \item
  $\mbb{D}_{\alpha-1}\subseteq [0,1)$.
  \end{enumerate}
  \end{minipage}
\end{alignat}   
The proof is straightforward by definition, cf. Appendix, Subsection \ref{S7.10}.

\begin{alignat}{1}
\label{eq8j}
& \begin{minipage}[t]{\linewidth-15mm}
  Let $\mbb{E}_{\alpha-1}=\emptyset$.
  \begin{enumerate}[\rm (a)]
  \item
  $\sigma_{\alpha-1}\in [0,1]$;
  \item
  $0\leq \bigfvee \mbb{DE}_{\alpha-1}\leq \sigma_{\alpha-1}\leq \bigfwedge \mbb{UE}_{\alpha-1}\leq 1$;
  \item
  $0\leq \bigfvee \mbb{D}_{\alpha-1}\leq \sigma_{\alpha-1}\leq \bigfwedge \mbb{U}_{\alpha-1}\leq 1$.
  \end{enumerate}
  \end{minipage}
\end{alignat}   
The proof is by case analysis whether $\mbb{DE}_{\alpha-1}$ and $\mbb{D}_{\alpha-1}$, or $\mbb{UE}_{\alpha-1}$ and $\mbb{U}_{\alpha-1}$ are empty, or not,
using (\ref{eq8jj}), (\ref{eq7a})--(\ref{eq7k}) and (\ref{eq8az})--(\ref{eq8d}), cf. Appendix, Subsection \ref{S7.11}.

The proof of the points (a--g) is technical, using (\ref{eq8g}), (\ref{eq8jj}), and (\ref{eq8j}), cf. Appendix, Subsection \ref{S7.12}.

So, in both Cases 1 and 2, (\ref{eq8f}) holds.
The induction is completed.
Thus, (\ref{eq8f}) holds.
\qed
\end{proof}

Let, for all $1\leq \alpha\leq \xi\leq \omega$ satisfying $\alpha<\omega$, ${\mc ICC}(\alpha)$ hold.
We put ${\mc V}=\bigcup_{\alpha\leq \xi\leq \omega,\, \alpha<\omega} {\mc V}_\alpha$.
\begin{alignat}{1}
\label{eq8ff}
& \begin{minipage}[t]{\linewidth-15mm}
  \begin{enumerate}[\rm (a)]
  \item
  ${\mc V}$ is a partial valuation ${\mc V} : {\mc A}\longrightarrow [0,1]$, 
  $\mi{dom}({\mc V})={\mc A}$;
  \item
  for all $\alpha\leq \xi\leq \omega$ satisfying $\alpha<\omega$, ${\mc V}_\alpha\subseteq {\mc V}$;
  \item[]
  for all $\varepsilon_1, \varepsilon_2\in \{\gu\}\cup \mi{GConj}_{{\mc A}^\gu}^{{\mc L}\cup \tilde{\mbb{W}}^*}$,
  \begin{enumerate}[\rm (c)]
  \item[\rm (c)]
  $\mi{atoms}(\varepsilon_1)\cup \mi{qatoms}(\varepsilon_1), \mi{atoms}(\varepsilon_2)\cup \mi{qatoms}(\varepsilon_2)\subseteq \mi{dom}({\mc V})$;
  \item[\rm (d)]
  if $\varepsilon_1\geql \varepsilon_2\in \mi{clo}$, then $\|\varepsilon_1\|^{\mc V}=\|\varepsilon_2\|^{\mc V}$;
  \item[\rm (e)]
  if $\varepsilon_1\gleq \varepsilon_2\in \mi{clo}$, then $\|\varepsilon_1\|^{\mc V}\leq \|\varepsilon_2\|^{\mc V}$;
  \item[\rm (f)]
  if $\varepsilon_1\gle \varepsilon_2\in \mi{clo}$, then $\|\varepsilon_1\|^{\mc V}<\|\varepsilon_2\|^{\mc V}$;
  \end{enumerate}
  \item[]
  for all $a\in \delta[\xi]\subseteq \mi{dom}({\mc V})$,
  \begin{enumerate}[\rm (g)]
  \item[\rm (g)]
  if $a\geql \gz\in \langle \mbb{S}\rangle$, then ${\mc V}(a)=0$;
  \item[\rm (h)]
  if $\gz\gle a\in \langle \mbb{S}\rangle$, then ${\mc V}(a)\in (0,1]$. 
  \end{enumerate}
  \end{enumerate}
  \end{minipage}
\end{alignat}
An immediate consequence of (\ref{eq8f}), cf. Appendix, Subsection \ref{S7.13}.
Note that for all $\varepsilon\in \{\gu\}\cup \mi{GConj}_{{\mc A}^\gu}^{{\mc L}\cup \tilde{\mbb{W}}^*}$,
$\mi{tcons}(\varepsilon)\subseteq \mi{atoms}(\varepsilon)\cup \mi{tcons}(\varepsilon)\cup \mi{qatoms}(\varepsilon)\subseteq {\mc A}^\gu\subseteq \mi{dom}({\mc V})={\mc A}$;
for all $\varepsilon\in \{\gz,\gu\}\cup \mi{GConj}_{\mc A}^{{\mc L}\cup \tilde{\mbb{W}}^*}$,
either $\varepsilon\in \{\gz,\gu\}\subseteq \mi{tcons}(\mbb{S})\subseteq {\mc A}$, 
or $\varepsilon\in \mi{GConj}_{\mc A}^{{\mc L}\cup \tilde{\mbb{W}}^*}$,
$\mi{tcons}(\varepsilon)\subseteq \mi{atoms}(\varepsilon)\cup \mi{tcons}(\varepsilon)\cup \mi{qatoms}(\varepsilon)\subseteq {\mc A}$;
$\mi{tcons}(\varepsilon)\subseteq \mi{dom}({\mc V})={\mc A}$.

We next list some auxiliary statements:

\begin{alignat}{1}
\label{eq8k}
& \begin{minipage}[t]{\linewidth-15mm}
  Let $\emptyset\neq A\subseteq_{\mc F} \mi{atoms}(\mi{clo}^{\mc H}(S))\cup \mi{tcons}(\mi{clo}^{\mc H}(S))\cup \mi{qatoms}(\mi{clo}^{\mc H}(S))$.
  There exist a deduction $C_1,\dots,C_n$, $C_\kappa\in \mi{GOrdCl}_{{\mc L}\cup \tilde{\mbb{W}}}$, $n\geq 1$, from $S$ by order hyperresolution,
  an associated first-order language ${\mc L}_n$, $S_n\subseteq \mi{GOrdCl}_{{\mc L}_n}$ such that 
  $A\subseteq \mi{atoms}(S_n)\cup \mi{tcons}(S_n)\cup \mi{qatoms}(S_n)$.
  \end{minipage}
\end{alignat}
The proof is by induction on $1\leq \mi{card}(A)<\omega$, cf. Appendix, Subsection \ref{S7.14}.

\begin{alignat}{1}
\label{eq8l}
& \begin{minipage}[t]{\linewidth-15mm}
  Let $\varepsilon_1, \varepsilon_2\in \{\gu\}\cup \mi{GConj}_{{\mc A}^\gu}^{{\mc L}\cup \tilde{\mbb{W}}^*}$, 
  $(\mi{atoms}(\varepsilon_1)\cup \mi{tcons}(\varepsilon_1)\cup \mi{qatoms}(\varepsilon_1))\cap (\mi{atoms}(\varepsilon_2)\cup \mi{tcons}(\varepsilon_2)\cup \mi{qatoms}(\varepsilon_2))=\emptyset$.
  \begin{enumerate}[\rm (a)]
  \item
  If $\{\varepsilon_1,\varepsilon_2\}\subseteq \mi{GConj}_{\mi{tcons}(S)\cap \overline{C}_{\mc L}}^{\mc L}$, 
  then either $\varepsilon_1\gle \varepsilon_2\in \mbb{S}$ or $\varepsilon_1\geql \varepsilon_2\in \mbb{S}$ or $\varepsilon_2\gle \varepsilon_1\in \mbb{S}$;
  \item
  if $\{\varepsilon_1,\varepsilon_2\}\not\subseteq \mi{GConj}_{\mi{tcons}(S)\cap \overline{C}_{\mc L}}^{\mc L}$,
  then either $\varepsilon_1\gleq \varepsilon_2\in \mbb{S}$ or $\varepsilon_2\gle \varepsilon_1\in \mbb{S}$.
  \end{enumerate}
  \end{minipage}
\end{alignat}
An immediate consequence of (\ref{eq8k}), cf. Appendix, Subsection \ref{S7.15}.

\begin{alignat}{1}
\label{eq8m}
& \begin{minipage}[t]{\linewidth-15mm}
  Let $C\in S$ and $e\in {\mc S}_{\mf M}$.
  $C(e|_{\mi{freevars}(C)})\in \mi{clo}^{\mc H}(S)$.
  \end{minipage}
\end{alignat}
The proof is a straightforward consequence of (\ref{eq8k}), cf. Appendix, Subsection \ref{S7.16}.

\begin{alignat}{1}
\label{eq8n}
& \begin{minipage}[t]{\linewidth-15mm}
  Let $Q x\, a\in \mi{qatoms}(\mbb{S})$, $Q\in \{\forall,\exists\}$, and $u\in {\mc U}_{\mf M}$.
  $a(x/u)\in \mi{atoms}(\mbb{S})$.
  \end{minipage}
\end{alignat}
The proof is a straightforward consequence of (\ref{eq8k}), cf. Appendix, Subsection \ref{S7.19}.

\begin{alignat}{1}
\label{eq8o}
& \begin{minipage}[t]{\linewidth-15mm}
  Let $\forall x\, a\in \mi{qatoms}(\mbb{S})$ and $u\in {\mc U}_{\mf M}$.
  ${\mc V}(\forall x\, a)\leq {\mc V}(a(x/u))$.
  \end{minipage}
\end{alignat}
The proof is a straightforward consequence of (\ref{eq8n}) and (\ref{eq8k}), cf. Appendix, Subsection \ref{S7.20}.

\begin{alignat}{1}
\label{eq8oo}
& \begin{minipage}[t]{\linewidth-15mm}
  Let $\exists x\, a\in \mi{qatoms}(\mbb{S})$ and $u\in {\mc U}_{\mf M}$.
  ${\mc V}(a(x/u))\leq {\mc V}(\exists x\, a)$.
  \end{minipage}
\end{alignat}
The proof is a straightforward consequence of (\ref{eq8n}) and (\ref{eq8k}), cf. Appendix, Subsection \ref{S7.21}.

\begin{alignat}{1}
\label{eq8p}
& \begin{minipage}[t]{\linewidth-15mm}
  Let $\forall x\, a\in \mi{qatoms}(\mbb{S})$, $u\in {\mc U}_{\mf M}$, $r\in \mbb{Q}^+$ such that $\forall x\, a\gle a(x/u)^r\in \mbb{S}$.
  $a(x/\tilde{w}_{(\pi_1^{-1}(\forall x\, a),\pi_2^{-1}(a(x/u)^r))})\gle a(x/u)^r\in \mbb{S}$.
  \end{minipage}
\end{alignat}
The proof is a straightforward consequence of (\ref{eq8n}) and (\ref{eq8k}), cf. Appendix, Subsection \ref{S7.22}.

\begin{alignat}{1}
\label{eq8pp}
& \begin{minipage}[t]{\linewidth-15mm}
  Let $\exists x\, a\in \mi{qatoms}(\mbb{S})$, $u\in {\mc U}_{\mf M}$, $r\in \mbb{Q}^+$ such that $a(x/u)^r\gle \exists x\, a\in \mbb{S}$.
  $a(x/u)^r\gle a(x/\tilde{w}_{(\pi_1^{-1}(\exists x\, a),\pi_2^{-1}(a(x/u)^r))})\in \mbb{S}$.
  \end{minipage}
\end{alignat}
The proof is a straightforward consequence of (\ref{eq8n}) and (\ref{eq8k}), cf. Appendix, Subsection \ref{S7.23}.

\begin{alignat}{1}
\label{eq8q}
& \begin{minipage}[t]{\linewidth-15mm}
  Let $\forall x\, a\in \mi{qatoms}(\mbb{S})$.
  ${\mc V}(\forall x\, a)=\bigfwedge_{u\in {\mc U}_{\mf M}} {\mc V}(a(x/u))$.
  \end{minipage}
\end{alignat}
The proof is a straightforward consequence of (\ref{eq8n}), (\ref{eq8o}), (\ref{eq8l}), and (\ref{eq8p}), cf. Appendix, Subsection \ref{S7.24}.

\begin{alignat}{1}
\label{eq8qq}
& \begin{minipage}[t]{\linewidth-15mm}
  Let $\exists x\, a\in \mi{qatoms}(\mbb{S})$.
  ${\mc V}(\exists x\, a)=\bigfvee_{u\in {\mc U}_{\mf M}} {\mc V}(a(x/u))$.
  \end{minipage}
\end{alignat}
The proof is a straightforward consequence of (\ref{eq8n}), (\ref{eq8oo}), (\ref{eq8l}), and (\ref{eq8pp}), cf. Appendix, Subsection \ref{S7.25}.

We are now in a position to define a model ${\mf M}$ of ${\mc L}\cup \tilde{\mbb{W}}$ of $S$.
We put
\begin{alignat*}{2}
f^{\mf M}(u_1,\dots,u_{\mi{ar}_{{\mc L}\cup \tilde{\mbb{W}}}(f)}) &= 
\left\{\begin{array}{ll}
       f(u_1,\dots,u_{\mi{ar}_{{\mc L}\cup \tilde{\mbb{W}}}(f)}) &\ \text{\it if}\ f\in \mi{Func}_{{\mc L}\cup \tilde{\mbb{W}}^*}, \\[1mm]
       \mi{cn}^*                                                 &\ \text{\it else},
       \end{array}
\right. \\[1mm]
                                                                  &\phantom{\mbox{}=\mbox{}} 
f\in \mi{Func}_{{\mc L}\cup \tilde{\mbb{W}}}, u_i\in {\mc U}_{\mf M}; \\[1mm]
p^{\mf M}(u_1,\dots,u_{\mi{ar}_{{\mc L}\cup \tilde{\mbb{W}}}(p)}) &= 
\left\{\begin{array}{ll}
       {\mc V}(p(u_1,\dots,u_{\mi{ar}_{{\mc L}\cup \tilde{\mbb{W}}}(p)})) &\ \text{\it if}\ p(u_1,\dots,u_{\mi{ar}_{{\mc L}\cup \tilde{\mbb{W}}}(p)})\in \mi{atoms}(\mbb{S}), \\[1mm]
       0                                                                  &\ \text{\it else},
       \end{array}
\right. \\[1mm]
                                                                  &\phantom{\mbox{}=\mbox{}}
p\in \mi{Pred}_{{\mc L}\cup \tilde{\mbb{W}}}, u_i\in {\mc U}_{\mf M}; \\[1mm]
{\mf M} &= \big({\mc U}_{\mf M},\{f^{\mf M} \,|\, f\in \mi{Func}_{{\mc L}\cup \tilde{\mbb{W}}}\},\{p^{\mf M} \,|\, p\in \mi{Pred}_{{\mc L}\cup \tilde{\mbb{W}}}\}\big)\ \text{is} \\
        &\phantom{\mbox{}=\mbox{}} \hspace{0.45mm}
           \text{an interpretation of}\ {\mc L}\cup \tilde{\mbb{W}}.
\end{alignat*}
Note that for all $f\in \mi{Func}_{{\mc L}\cup \tilde{\mbb{W}}}=\mi{Func}_{\mc L}\cup \tilde{\mbb{W}}$, $\mi{Func}_{\mc L}\cap \tilde{\mbb{W}}=\emptyset$,
either $f\in \mi{Func}_{\mc L}$, $\mi{ar}_{{\mc L}\cup \tilde{\mbb{W}}}(f)=\mi{ar}_{\mc L}(f)$,
or $f\in \tilde{\mbb{W}}$, $\mi{ar}_{{\mc L}\cup \tilde{\mbb{W}}}(f)=0$;
for all $p\in \mi{Pred}_{{\mc L}\cup \tilde{\mbb{W}}}=\mi{Pred}_{\mc L}$, $\mi{ar}_{{\mc L}\cup \tilde{\mbb{W}}}(p)=\mi{ar}_{\mc L}(p)$.

We get the following preliminary statements:

\begin{alignat}{1}
\label{eq8r}
& \begin{minipage}[t]{\linewidth-15mm}
  \begin{enumerate}[\rm (a)]
  \item
  For all $t\in \mi{Term}_{{\mc L}\cup \tilde{\mbb{W}}^*}$ and $e\in {\mc S}_{\mf M}$, $\|t\|_e^{\mf M}=\|t(e|_{\mi{vars}(t)})\|_e^{\mf M}=t(e|_{\mi{vars}(t)})$;
  \item
  for all $a\in \mi{Atom}_{{\mc L}\cup \tilde{\mbb{W}}^*}\cup \{\gz,\gu\}\cup \overline{C}_{\mc L}\cup \mi{QAtom}_{{\mc L}\cup \tilde{\mbb{W}}^*}$ and $e\in {\mc S}_{\mf M}$,
  $\|a\|_e^{\mf M}=\|a(e|_{\mi{freevars}(a)})\|_e^{\mf M}$;
  \item
  for all $p\in \mi{Pow}_{{\mc L}\cup \tilde{\mbb{W}}^*}$ and $e\in {\mc S}_{\mf M}$, $\|p\|_e^{\mf M}=\|p(e|_{\mi{freevars}(p)})\|_e^{\mf M}$;
  \item
  for all $\Cn\in \mi{Conj}_{{\mc L}\cup \tilde{\mbb{W}}^*}$ and $e\in {\mc S}_{\mf M}$, $\|\Cn\|_e^{\mf M}=\|\Cn(e|_{\mi{freevars}(\Cn)})\|_e^{\mf M}$;
  \item
  for all $l\in \mi{OrdLit}_{{\mc L}\cup \tilde{\mbb{W}}^*}$ and $e\in {\mc S}_{\mf M}$, $\|l\|_e^{\mf M}=\|l(e|_{\mi{freevars}(l)})\|_e^{\mf M}$.
  \end{enumerate}
  \end{minipage}
\end{alignat}
The proof is by induction on $t$ and by definition, cf. Appendix, Subsection \ref{S7.26}.

\begin{alignat}{1}
\label{eq8s}
& \begin{minipage}[t]{\linewidth-15mm}
  \begin{enumerate}[\rm (a)]
  \item
  For all $a\in {\mc A}$ and $e\in {\mc S}_{\mf M}$, $\|a\|_e^{\mf M}={\mc V}(a)$;
  \item
  for all $\varepsilon\in \{\gz,\gu\}\cup \mi{GConj}_{\mc A}^{{\mc L}\cup \tilde{\mbb{W}}^*}$ and $e\in {\mc S}_{\mf M}$, $\|\varepsilon\|_e^{\mf M}=\|\varepsilon\|^{\mc V}$. 
  \end{enumerate}
  \end{minipage}
\end{alignat}
The proof is a straightforward consequence of (\ref{eq8r}), (\ref{eq8n}), (\ref{eq8q}), and (\ref{eq8qq}), cf. Appendix, Subsection \ref{S7.27}.

\begin{alignat}{1}
\label{eq8t}
& \begin{minipage}[t]{\linewidth-15mm}
  For all $l\in \mbb{S}$ and $e\in {\mc S}_{\mf M}$, ${\mf M}\models_e l$.  
  \end{minipage}
\end{alignat}
The proof is a straightforward consequence of (\ref{eq8ff}) and (\ref{eq8s}), cf. Appendix, Subsection \ref{S7.28}.

Let $C\in S\subseteq \mi{OrdCl}_{\mc L}$ and $e\in {\mc S}_{\mf M}$.
Then $C(e|_{\mi{freevars}(C)})\underset{\text{(\ref{eq8m})}}{\in} \mi{clo}^{\mc H}(S)$;
$e|_{\mi{freevars}(C)}\in \mi{Subst}_{{\mc L}\cup \tilde{\mbb{W}}^*}$ is applicable to $C$;
there exists $l^*\in C(e|_{\mi{freevars}(C)})=\{l(e|_{\mi{freevars}(C)}) \,|\, l\in C\}$ satisfying $l^*\in \mbb{S}$; 
by (\ref{eq8t}) for $l^*$, ${\mf M}\models_e l^*$;
there exists $l^{**}\in C$ satisfying 
$l^{**}\in \mi{OrdLit}_{\mc L}$,
$\mi{freevars}(l^{**})\subseteq \mi{dom}(e|_{\mi{freevars}(C)})=\mi{freevars}(C)\subseteq_{\mc F} \mi{Var}_{\mc L}$,
$e|_{\mi{freevars}(l^{**})}\subseteq e|_{\mi{freevars}(C)}$,
$e|_{\mi{freevars}(l^{**})}\in \mi{Subst}_{{\mc L}\cup \tilde{\mbb{W}}^*}$,
$\mi{dom}(e|_{\mi{freevars}(l^{**})})=\mi{freevars}(l^{**})$;
$e|_{\mi{freevars}(C)}$ and $e|_{\mi{freevars}(l^{**})}$ are applicable to $l^{**}$;
$l^*=l^{**}(e|_{\mi{freevars}(C)})=l^{**}(e|_{\mi{freevars}(l^{**})})$; 
by (\ref{eq8r}) for $l^{**}$, $\|l^{**}\|_e^{\mf M}=\|l^*\|_e^{\mf M}=\|l^{**}(e|_{\mi{freevars}(l^{**})})\|_e^{\mf M}=1$;
${\mf M}\models_e l^{**}\in C$,
${\mf M}\models_e C$;
for all $C\in S$ and $e\in {\mc S}_{\mf M}$, ${\mf M}\models_e C$;
${\mf M}\models S$;
${\mf M}|_{\mc L}$ is a model of $S$ of ${\mc L}$;
(ii) holds.

Let $S$ be satisfiable.
Then there exist a model ${\mf A}$ of $S$ of ${\mc L}$ and an expansion ${\mf A}^*$ of ${\mf A}$ to ${\mc L}\cup \tilde{\mbb{W}}$ satisfying ${\mf A}^*\models \mi{clo}^{\mc H}(S)$;
${\mf A}^*\not\models \square$,
$\square\not\in \mi{clo}^{\mc H}(S)=
                \{\bigvee_{j=0}^{m_\iota} \varepsilon_j^\iota\diamond_j^\iota \upsilon_j^\iota \,|\, \varepsilon_j^\iota, \upsilon_j^\iota\in \{\gz,\gu\}\cup \mi{GConj}_{{\mc L}\cup \tilde{\mbb{W}}},
                                                                                                     \diamond_j^\iota\in \{\geql,\gleq,\gle\}, \iota<\gamma\}\subseteq \mi{GOrdCl}_{{\mc L}\cup \tilde{\mbb{W}}}$,
$1\leq \gamma\leq \omega$;
for all $\iota<\gamma$, ${\mf A}^*\models \bigvee_{j=0}^{m_\iota} \varepsilon_j^\iota\diamond_j^\iota \upsilon_j^\iota\in \mi{clo}^{\mc H}(S)$;
there exists ${\mc S}^*\in {\mc S}\mi{el}(\{\{j \,|\, j\leq m_\iota\}_\iota \,|\, \iota<\gamma\})$ satisfying 
for all $\iota<\gamma$ that ${\mf A}^*\models \varepsilon_{{\mc S}^*(\iota)}^\iota\diamond_{{\mc S}^*(\iota)}^\iota \upsilon_{{\mc S}^*(\iota)}^\iota$;
${\mf A}^*\models \mbb{S}=\{\varepsilon_{{\mc S}^*(\iota)}^\iota\diamond_{{\mc S}^*(\iota)}^\iota \upsilon_{{\mc S}^*(\iota)}^\iota \,|\, \varepsilon_{{\mc S}^*(\iota)}^\iota, \upsilon_{{\mc S}^*(\iota)}^\iota\in \{\gz,\gu\}\cup \mi{GConj}_{{\mc L}\cup \tilde{\mbb{W}}},
                                                                                                                                          \diamond_{{\mc S}^*(\iota)}^\iota\in \{\geql,\gleq,\gle\}, \iota<\gamma\}\subseteq \mi{GOrdCl}_{{\mc L}\cup \tilde{\mbb{W}}}$.
Let there exist a contradiction of $\mbb{S}$.
We distinguish four cases for $\mbb{S}$.

Case 1: 
There exists $l^*\in \mbb{S}\subseteq \mi{GOrdCl}_{{\mc L}\cup \tilde{\mbb{W}}}$ such that $l^*\in \mi{GOrdLit}_{{\mc L}\cup \tilde{\mbb{W}}}$ is a contradiction.
Then ${\mf A}^*\not\models l^*$,
${\mf A}^*\models \mbb{S}$,
${\mf A}^*\models l^*\in \mbb{S}$, which is a contradiction.

Case 2:
There exist $\{l_0,\dots,l_n\}\subseteq \mbb{S}\subseteq \mi{GOrdCl}_{{\mc L}\cup \tilde{\mbb{W}}}$ being guarded with respect to $\mbb{S}$,
$\{l_0,\dots,l_n\}\subseteq \mi{GOrdLit}_{\mi{GAtom}_{{\mc L}\cup \tilde{\mbb{W}}}\cup \{\gu\}\cup \overline{C}_{\mc L}\cup \mi{GQAtom}_{{\mc L}\cup \tilde{\mbb{W}}}}^{{\mc L}\cup \tilde{\mbb{W}}}$,
$\langle l_0\rangle,\dots,\langle l_n\rangle\in \mi{GLit}_{\mi{GAtom}_{{\mc L}\cup \tilde{\mbb{W}}}\cup \{\gu\}\cup \overline{C}_{\mc L}\cup \mi{GQAtom}_{{\mc L}\cup \tilde{\mbb{W}}}}^{{\mc L}\cup \tilde{\mbb{W}}}$, 
$r_0,\dots,r_n\in \mbb{Q}^+$ such that 
$\bigmult_{i=0}^n \langle l_i\rangle^{r_i}\in 
 \mi{GLit}_{\mi{GAtom}_{{\mc L}\cup \tilde{\mbb{W}}}\cup \{\gu\}\cup \overline{C}_{\mc L}\cup \mi{GQAtom}_{{\mc L}\cup \tilde{\mbb{W}}}}^{{\mc L}\cup \tilde{\mbb{W}}}$ is a contradiction.
Then ${\mf A}^*\not\models \bigmult_{i=0}^n \langle l_i\rangle^{r_i}$,
${\mf A}^*\models \mbb{S}$,
${\mf A}^*\models \{l_0,\dots,l_n\}\subseteq \mbb{S}$,
${\mf A}^*\models \langle l_0\rangle,\dots,\langle l_n\rangle$,
${\mf A}^*\models \bigmult_{i=0}^n \langle l_i\rangle^{r_i}$, which is a contradiction.

Case 3:
There exists $\varepsilon_1^*\diamond^* \varepsilon_2^*\in \mbb{S}\subseteq \mi{GOrdCl}_{{\mc L}\cup \tilde{\mbb{W}}}$, 
$\varepsilon_1^*\in \{\gu\}\cup \mi{GConj}_{{\mc L}\cup \tilde{\mbb{W}}}$, $\diamond^*\in \{\geql,\gleq\}$, $\varepsilon_2^*\in \{\gz\}\cup \mi{GConj}_{{\mc L}\cup \tilde{\mbb{W}}}$, such that
$\{\gz\gle a \,|\, a\in \mi{atoms}(\varepsilon_1^*)\cup \mi{qatoms}(\varepsilon_1^*)\}\subseteq \mbb{S}\subseteq \mi{GOrdCl}_{{\mc L}\cup \tilde{\mbb{W}}}$, and 
if $\varepsilon_2^*\in \mi{GConj}_{{\mc L}\cup \tilde{\mbb{W}}}$, there exists $a^*\in \mi{atoms}(\varepsilon_2^*)\cup \mi{qatoms}(\varepsilon_2^*)$ satisfying $a^*\geql \gz\in \mbb{S}\subseteq \mi{GOrdCl}_{{\mc L}\cup \tilde{\mbb{W}}}$.
Then ${\mf A}^*\models \mbb{S}$;
for all $c\in \mi{tcons}(\varepsilon_1^*)\subseteq \{\gu\}\cup \overline{C}_{\mc L}$,
either $c=\gu$, $\|c\|^{{\mf A}^*}=\|\gu\|^{{\mf A}^*}=1$,
or $c\in \overline{C}_{\mc L}$, $\|c\|^{{\mf A}^*}=\underline{c}\in C_{\mc L}\subseteq (0,1)$;
$\|c\|^{{\mf A}^*}\in (0,1]$;
for all $a\in \mi{atoms}(\varepsilon_1^*)\cup \mi{qatoms}(\varepsilon_1^*)$,  
${\mf A}^*\models \gz\gle a\in \mbb{S}$,
$\|\gz\gle a\|^{{\mf A}^*}=\|\gz\|^{{\mf A}^*}\fle \|a\|^{{\mf A}^*}=1$,
$\|\gz\|^{{\mf A}^*}=0<\|a\|^{{\mf A}^*}\in (0,1]$;
$\|\varepsilon_1^*\|^{{\mf A}^*}\in (0,1]$,
either $\varepsilon_2^*=\gz$, $\|\varepsilon_2^*\|^{{\mf A}^*}=\|\gz\|^{{\mf A}^*}=0$,
or $\varepsilon_2^*\in \mi{GConj}_{{\mc L}\cup \tilde{\mbb{W}}}$,
$a^*\in \mi{atoms}(\varepsilon_2^*)\cup \mi{qatoms}(\varepsilon_2^*)$,
${\mf A}^*\models a^*\geql \gz\in \mbb{S}$, 
$\|a^*\geql \gz\|^{{\mf A}^*}=\|a\|^{{\mf A}^*}\feql \|\gz\|^{{\mf A}^*}=1$,
$\|a^*\|^{{\mf A}^*}=\|\gz\|^{{\mf A}^*}=0$,
$\|\varepsilon_2^*\|^{{\mf A}^*}=0$;
$\|\varepsilon_1^*\|^{{\mf A}^*}>\|\varepsilon_2^*\|^{{\mf A}^*}=0$,
either $\diamond^*=\geql$,
$\|\varepsilon_1^*\diamond^* \varepsilon_2^*\|^{{\mf A}^*}=\|\varepsilon_1^*\geql \varepsilon_2^*\|^{{\mf A}^*}=\|\varepsilon_1^*\|^{{\mf A}^*}\feql \|\varepsilon_2^*\|^{{\mf A}^*}=0$,
${\mf A}^*\not\models \varepsilon_1^*\geql \varepsilon_2^*$,
or $\diamond^*=\gleq$,
$\|\varepsilon_1^*\diamond^* \varepsilon_2^*\|^{{\mf A}^*}=\|\varepsilon_1^*\gleq \varepsilon_2^*\|^{{\mf A}^*}=\|\varepsilon_1^*\|^{{\mf A}^*}\fleq \|\varepsilon_2^*\|^{{\mf A}^*}=0$,
${\mf A}^*\not\models \varepsilon_1^*\gleq \varepsilon_2^*$;
${\mf A}^*\not\models \varepsilon_1^*\diamond^* \varepsilon_2^*$,
${\mf A}^*\models \varepsilon_1^*\diamond^* \varepsilon_2^*\in \mbb{S}$, which is a contradiction.

Case 4:
There exist $\varepsilon^*\gle \Cn^*\in \mbb{S}\subseteq \mi{GOrdCl}_{{\mc L}\cup \tilde{\mbb{W}}}$, 
$\varepsilon^*\in \{\gz\}\cup \mi{GConj}_{{\mc L}\cup \tilde{\mbb{W}}}$, $\Cn^*\in \mi{GConj}_{{\mc L}\cup \tilde{\mbb{W}}}$, and 
$a^*\in \mi{atoms}(\Cn^*)\cup \mi{qatoms}(\Cn^*)$ such that $a^*\geql \gz\in \mbb{S}\subseteq \mi{GOrdCl}_{{\mc L}\cup \tilde{\mbb{W}}}$.
Then ${\mf A}^*\models \mbb{S}$,
${\mf A}^*\models a^*\geql \gz\in \mbb{S}$, 
$\|a^*\geql \gz\|^{{\mf A}^*}=\|a\|^{{\mf A}^*}\feql \|\gz\|^{{\mf A}^*}=1$,
$\|a^*\|^{{\mf A}^*}=\|\gz\|^{{\mf A}^*}=0$,
$\|\varepsilon^*\|^{{\mf A}^*}\geq \|\Cn^*\|^{{\mf A}^*}=0$,
$\|\varepsilon^*\gle \Cn^*\|^{{\mf A}^*}=\|\varepsilon^*\|^{{\mf A}^*}\fle \|\Cn^*\|^{{\mf A}^*}=0$,
${\mf A}^*\not\models \varepsilon^*\gle \Cn^*$,
${\mf A}^*\models \varepsilon^*\gle \Cn^*\in \mbb{S}$, which is a contradiction.

So, there does not exist a contradiction of $\mbb{S}$.

Let $1\leq \alpha\leq \xi\leq \omega$ such that $\alpha<\omega$.
Then $\alpha-1<\alpha\leq \xi\leq \omega$,
$\delta(\alpha-1)\in \mi{atoms}(\mbb{S})\cup \mi{qatoms}(\mbb{S})$;
by (\ref{eq8f}a) for $\alpha-1$, $\delta(\alpha-1)\not\in \mi{dom}({\mc V}_{\alpha-1})=\mi{tcons}(\mbb{S})\cup \delta[\alpha-1]$.
We distinguish two cases for $\mbb{E}_{\alpha-1}$.

Case 5:
$\mbb{E}_{\alpha-1}=\emptyset$.
Then, by (\ref{eq8j}b), $0\leq \bigfvee \mbb{DE}_{\alpha-1}\leq \sigma_{\alpha-1}\leq \bigfwedge \mbb{UE}_{\alpha-1}\leq 1$;
by (\ref{eq8j}c), $0\leq \bigfvee \mbb{D}_{\alpha-1}\leq \sigma_{\alpha-1}\leq \bigfwedge \mbb{U}_{\alpha-1}\leq 1$;
\begin{alignat*}{1}
& 0\leq \mi{max}(\bigfvee \mbb{DE}_{\alpha-1},\bigfvee \mbb{D}_{\alpha-1})\leq \\
& \sigma_{\alpha-1}=\frac{\mi{max}(\bigfvee \mbb{DE}_{\alpha-1},\bigfvee \mbb{D}_{\alpha-1})+\mi{min}(\bigfwedge \mbb{UE}_{\alpha-1},\bigfwedge \mbb{U}_{\alpha-1})}{2}\leq \\
& \mi{min}(\bigfwedge \mbb{UE}_{\alpha-1},\bigfwedge \mbb{U}_{\alpha-1})\leq 1.                     
\end{alignat*}
We proceed by contradiction and assume that ${\mc ICC}(\alpha)$ does not hold.
Then one of the two situations excluded by ${\mc ICC}(\alpha)$ occurs; they are treated in Cases 5.1 and 5.2.
In both cases, we use a technique which we call the introduction of $q$-numbers.
Its idea is as follows.
The model ${\mf A}^*$ satisfies a strict inequality between $\|\delta(\alpha-1)\|^{{\mf A}^*}$ and some bound given by $\varepsilon_1^*$, $\varepsilon_2^*$, and $r^*$, 
whereas in the partial valuation ${\mc V}_{\alpha-1}$, the corresponding bound coincides with a supremum or an infimum.
We choose an atom, a quantified atom, or an intermediate truth constant $b^*$ such that $b^*\in \mi{dom}({\mc V}_{\alpha-1})$ and $\|b^*\|^{{\mf A}^*}\in (0,1)$, and
express $\|\delta(\alpha-1)\|^{{\mf A}^*}$ and the bound, if it is non-zero, as the powers $\left(\|b^*\|^{{\mf A}^*}\right)^{w_b^*}$ and $\left(\|b^*\|^{{\mf A}^*}\right)^{v_b^*}$ with real exponents.
Since the function $\left(\|b^*\|^{{\mf A}^*}\right)^x$ is strictly decreasing in $x$, the strict inequality yields $w_b^*<v_b^*$ in Case 5.1 and $v_b^*<w_b^*$ in Case 5.2.
The rational numbers are dense in the real ones; therefore, there exists a rational number $q_b^*$ strictly between $w_b^*$ and $v_b^*$.
If the bound is equal to $0$ in Case 5.1, then $v_b^*$ does not exist, and it suffices to take a rational number $q_b^*>w_b^*$.
The exponents $w_b^*$ and $v_b^*$ may be irrational, and then they cannot occur in order literals.
In contrast, $q_b^*$ is a positive rational number, so $(b^*)^{q_b^*}$ is a conjunction of our language and can be incorporated into order literals.
It serves as a witness of the gap between $\delta(\alpha-1)$ and the bound: 
the order literal $(b^*)^{q_b^*}\gle \delta(\alpha-1)$ in Case 5.1, and $\delta(\alpha-1)\gle (b^*)^{q_b^*}$ in Case 5.2, belongs to $\mbb{S}$, 
because $\mbb{S}$ decides every order dichotomy and ${\mf A}^*$ is a model of $\mbb{S}$.
Hence, ${\mc V}_{\alpha-1}(b^*)^{q_b^*}$ belongs to $\mbb{D}_{\alpha-1}$ and $\mbb{U}_{\alpha-1}$, respectively, and 
is bounded by $\bigfvee \mbb{D}_{\alpha-1}$ from above and by $\bigfwedge \mbb{U}_{\alpha-1}$ from below, respectively.
On the other side, $(b^*)^{q_b^*}$ is also separated from the bound by a strict order literal of $\mi{clo}$, which gives the opposite strict inequality in ${\mc V}_{\alpha-1}$, a contradiction.
If the bound is equal to $0$ in ${\mf A}^*$, a contradiction is reached in a similar way, cf. Case 5.1.1.1.
We get two cases for $\bigfvee \mbb{D}_{\alpha-1}$ and $\bigfwedge \mbb{U}_{\alpha-1}$.

Case 5.1:
There exists $\varepsilon_1^*\gle (\varepsilon_2^*\mult \delta(\alpha-1)^{r^*})\in \langle \mbb{S}\rangle\cup \mi{clo}$,
$\varepsilon_1^*\in \{\gz\}\cup \mi{GConj}_{\mc A}^{{\mc L}\cup \tilde{\mbb{W}}^*}$, 
$\varepsilon_2^*\in \{\gu\}\cup \mi{GConj}_{\mc A}^{{\mc L}\cup \tilde{\mbb{W}}^*}$,
$\mi{atoms}(\varepsilon_i^*)\cup \mi{qatoms}(\varepsilon_i^*)\subseteq \mi{dom}({\mc V}_{\alpha-1})$, 
$\|\varepsilon_1^*\|^{{\mc V}_{\alpha-1}}<\|\varepsilon_2^*\|^{{\mc V}_{\alpha-1}}$,
$r^*\in \mbb{Q}^+$, such that
$\bigfvee \mbb{D}_{\alpha-1}=\mi{min}(\bigfwedge \mbb{UE}_{\alpha-1},\bigfwedge \mbb{U}_{\alpha-1})=\left(\frac{\|\varepsilon_1^*\|^{{\mc V}_{\alpha-1}}}
                                                                                                               {\|\varepsilon_2^*\|^{{\mc V}_{\alpha-1}}}\right)^{\frac{1}{r^*}}$.
Then ${\mf A}^*\models \mbb{S}$,
${\mf A}^*\models \langle \mbb{S}\rangle$,
${\mf A}^*\models \mi{clo}$,
$\|\varepsilon_1^*\|^{{\mc V}_{\alpha-1}}\in [0,1)$,
$\|\varepsilon_2^*\|^{{\mc V}_{\alpha-1}}\in (0,1]$,
$\left(\frac{\|\varepsilon_1^*\|^{{\mc V}_{\alpha-1}}}
            {\|\varepsilon_2^*\|^{{\mc V}_{\alpha-1}}}\right)^{\frac{1}{r^*}}\in [0,1)$,
${\mf A}^*\models \varepsilon_1^*\gle (\varepsilon_2^*\mult \delta(\alpha-1)^{r^*})\in \langle \mbb{S}\rangle\cup \mi{clo}$,
$\|\varepsilon_1^*\gle (\varepsilon_2^*\mult \delta(\alpha-1)^{r^*})\|^{{\mf A}^*}=
 \|\varepsilon_1^*\|^{{\mf A}^*}\fle \|\varepsilon_2^*\|^{{\mf A}^*}\fswedge \left(\|\delta(\alpha-1)\|^{{\mf A}^*}\right)^{r^*}=1$,
$\|\varepsilon_1^*\|^{{\mf A}^*}<\|\varepsilon_2^*\|^{{\mf A}^*}\fswedge \left(\|\delta(\alpha-1)\|^{{\mf A}^*}\right)^{r^*}\leq \|\varepsilon_2^*\|^{{\mf A}^*}$,
$\|\varepsilon_1^*\|^{{\mf A}^*}\in [0,1)$, 
$\|\varepsilon_2^*\|^{{\mf A}^*}, \left(\|\delta(\alpha-1)\|^{{\mf A}^*}\right)^{r^*}\in (0,1]$,
$\left(\frac{\|\varepsilon_1^*\|^{{\mf A}^*}}
            {\|\varepsilon_2^*\|^{{\mf A}^*}}\right)^{\frac{1}{r^*}}\in [0,1)$,
$\|\delta(\alpha-1)\|^{{\mf A}^*}=\left(\|\delta(\alpha-1)\|^{{\mf A}^*}\right)^{\frac{r^*}{r^*}}\in (0,1]$,
$\mbb{E}_{\alpha-1}=\emptyset$.
We get two cases for $\bigfwedge \mbb{UE}_{\alpha-1}\underset{\text{(\ref{eq8j}b)}}{\in} [0,1]$ and $\bigfwedge \mbb{U}_{\alpha-1}\underset{\text{(\ref{eq8j}c)}}{\in} [0,1]$.

Case 5.1.1:
$\bigfwedge \mbb{UE}_{\alpha-1}<\bigfwedge \mbb{U}_{\alpha-1}\in [0,1]$.
Then ${\mf A}^*\models \mbb{S}$,
$\mi{atoms}(\varepsilon_1^*)\cup \mi{qatoms}(\varepsilon_1^*), \mi{atoms}(\varepsilon_2^*)\cup \mi{qatoms}(\varepsilon_2^*)\subseteq \mi{dom}({\mc V}_{\alpha-1})$,
$\|\varepsilon_2^*\|^{{\mc V}_{\alpha-1}}, \|\varepsilon_2^*\|^{{\mf A}^*}\in (0,1]$,
$\bigfwedge \mbb{UE}_{\alpha-1}=\mi{min}(\bigfwedge \mbb{UE}_{\alpha-1},\bigfwedge \mbb{U}_{\alpha-1})=\left(\frac{\|\varepsilon_1^*\|^{{\mc V}_{\alpha-1}}}
                                                                                                                  {\|\varepsilon_2^*\|^{{\mc V}_{\alpha-1}}}\right)^{\frac{1}{r^*}}\in [0,1)$,
$\bigfwedge \emptyset=1$,
$\mbb{UE}_{\alpha-1}\neq \emptyset$;
there exists $\delta(\alpha-1)^{u^*}\gleq \upsilon^*\in \mi{clo}$, 
$u^*\in \mbb{Q}^+$,
$\upsilon^*\in \mi{GConj}_{{\mc A}^\gu}^{{\mc L}\cup \tilde{\mbb{W}}^*}=\mi{GConj}_{\mc A}^{{\mc L}\cup \tilde{\mbb{W}}^*}$,
$\mi{atoms}(\upsilon^*)\cup \mi{qatoms}(\upsilon^*)\subseteq \mi{dom}({\mc V}_{\alpha-1})$, satisfying
$1>\left(\|\upsilon^*\|^{{\mc V}_{\alpha-1}}\right)^{\frac{1}{u^*}}\in \mbb{UE}_{\alpha-1}\underset{\text{(\ref{eq8jj}a)}}{\subseteq} (0,1]$;
$\|\upsilon^*\|^{{\mc V}_{\alpha-1}}=\left(\|\upsilon^*\|^{{\mc V}_{\alpha-1}}\right)^{\frac{u^*}{u^*}}\in (0,1)$;
there exist $\{l_0^*,\dots,l_{n^*}^*\}\subseteq \mbb{S}$ being guarded with respect to $\mbb{S}$,
$\langle l_0^*\rangle,\dots,\langle l_{n^*}^*\rangle\in \langle \mbb{S}\rangle$, $u_0^*,\dots,u_{n^*}^*\in \mbb{Q}^+$ satisfying 
$\delta(\alpha-1)^{u^*}\gleq \upsilon^*=\mi{reduced}(\bigmult_{i=0}^{n^*} \langle l_i^*\rangle^{u_i^*})\in \mi{clo}$;
$\mi{atoms}(\upsilon^*)\cup \mi{qatoms}(\upsilon^*)\subseteq 
 \mi{atoms}(\mi{reduced}(\bigmult_{i=0}^{n^*} \langle l_i^*\rangle^{u_i^*}))\cup \mi{qatoms}(\mi{reduced}(\bigmult_{i=0}^{n^*} \langle l_i^*\rangle^{u_i^*}))\underset{\text{(\ref{eq7g})}}{\subseteq}
 \mi{atoms}(\bigmult_{i=0}^{n^*} \langle l_i^*\rangle^{u_i^*})\cup \mi{qatoms}(\bigmult_{i=0}^{n^*} \langle l_i^*\rangle^{u_i^*})=
 \mi{atoms}(l_0^*,\dots,l_{n^*}^*)\cup \mi{qatoms}(l_0^*,\dots,l_{n^*}^*)$,
$\{\gz\gle a \,|\, a\in \mi{atoms}(\upsilon^*)\cup \mi{qatoms}(\upsilon^*)\}\subseteq \{\gz\gle a \,|\, a\in \mi{atoms}(l_0^*,\dots,l_{n^*}^*)\cup \mi{qatoms}(l_0^*,\dots,l_{n^*}^*)\}\subseteq \mbb{S}$,
$\mi{atoms}(\upsilon^*)\cup \mi{tcons}(\upsilon^*)\cup \mi{qatoms}(\upsilon^*)\subseteq {\mc A}^\gu=\mi{atoms}(\mbb{S})\cup \{\gu\}\cup (\mi{tcons}(\mbb{S})\cap \overline{C}_{\mc L})\cup \mi{qatoms}(\mbb{S})$,
$\mi{tcons}(\upsilon^*)\subseteq \mi{tcons}(\mbb{S})\cap \overline{C}_{\mc L}\subseteq \mi{dom}({\mc V}_{\alpha-1})$, 
$\mi{atoms}(\upsilon^*)\cup \mi{tcons}(\upsilon^*)\cup \mi{qatoms}(\upsilon^*)\subseteq \mi{atoms}(\mbb{S})\cup (\mi{tcons}(\mbb{S})\cap \overline{C}_{\mc L})\cup \mi{qatoms}(\mbb{S})$;
for all $c\in \mi{tcons}(\upsilon^*)\subseteq \mi{tcons}(\mbb{S})\cap \overline{C}_{\mc L}$,
$\|c\|^{{\mf A}^*}=\underline{c}\in C_{\mc L}\subseteq (0,1)$;
for all $a\in \mi{atoms}(\upsilon^*)\cup \mi{qatoms}(\upsilon^*)$,
${\mf A}^*\models \gz\gle a\in \mbb{S}$,
$\|\gz\gle a\|^{{\mf A}^*}=\|\gz\|^{{\mf A}^*}\fle \|a\|^{{\mf A}^*}=1$,
$\|\gz\|^{{\mf A}^*}=0<\|a\|^{{\mf A}^*}\in (0,1]$;
$\|\upsilon^*\|^{{\mf A}^*}\in (0,1]$,
$(\mi{atoms}(\upsilon^*)\cup \mi{tcons}(\upsilon^*)\cup \mi{qatoms}(\upsilon^*))\cap (\mi{atoms}(\gu)\cup \mi{tcons}(\gu)\cup \mi{qatoms}(\gu))=
 (\mi{atoms}(\upsilon^*)\cup \overline{C}_{\mc L}\cup \mi{qatoms}(\upsilon^*))\cap \{\gu\}=\emptyset$,
$\gu\not\in \mi{GConj}_{\mi{tcons}(S)\cap \overline{C}_{\mc L}}^{\mc L}$;
by (\ref{eq8l}b) for $\gu$ and $\upsilon^*$, either $\gu\gleq \upsilon^*\in \mbb{S}$ or $\upsilon^*\gle \gu\in \mbb{S}$;
either $\gu\gleq \upsilon^*\in \mbb{S}$,
${\mc A}^\gu=\mi{atoms}(\mbb{S})\cup \{\gu\}\cup (\mi{tcons}(\mbb{S})\cap \overline{C}_{\mc L})\cup \mi{qatoms}(\mbb{S})\subseteq
             \mi{GAtom}_{{\mc L}\cup \tilde{\mbb{W}}^*}\cup \{\gu\}\cup \overline{C}_{\mc L}\cup \mi{GQAtom}_{{\mc L}\cup \tilde{\mbb{W}}^*}$,
$\gu\gleq \upsilon^*\in \mi{GOrdLit}_{{\mc A}^\gu}^{{\mc L}\cup \tilde{\mbb{W}}^*}\subseteq
                        \mi{GOrdLit}_{\mi{GAtom}_{{\mc L}\cup \tilde{\mbb{W}}^*}\cup \{\gu\}\cup \overline{C}_{\mc L}\cup \mi{GQAtom}_{{\mc L}\cup \tilde{\mbb{W}}^*}}^{{\mc L}\cup \tilde{\mbb{W}}^*}$,
$\upsilon^*\neq \gz, \gu$,
$\upsilon^*\not\sqsubseteq \gu$;
$\gu\gleq \upsilon^*$ is not a contradiction or a tautology;
$\{\gu\gleq \upsilon^*\}\subseteq \mbb{S}$ is guarded with respect to $\mbb{S}$;
$\gu\gleq \upsilon^*\in \langle \mbb{S}\rangle$,
$\gu\gleq \upsilon^*=\mi{reduced}(\gu\gleq \upsilon^*)\in \mi{clo}$;
by (\ref{eq8f}d) for $\alpha-1<\xi\leq \omega$, ${\mc V}_{\alpha-1}(\gu)=1\leq \|\upsilon^*\|^{{\mc V}_{\alpha-1}}$, which is a contradiction with $\|\upsilon^*\|^{{\mc V}_{\alpha-1}}\in (0,1)$;
or $\upsilon^*\gle \gu\in \mbb{S}$;
${\mf A}^*\models \upsilon^*\gle \gu\in \mbb{S}$,
$\|\upsilon^*\gle \gu\|^{{\mf A}^*}=\|\upsilon^*\|^{{\mf A}^*}\fle \|\gu\|^{{\mf A}^*}=1$,
$\|\upsilon^*\|^{{\mf A}^*}<\|\gu\|^{{\mf A}^*}=1$,
$\|\upsilon^*\|^{{\mf A}^*}\in (0,1)$;
there exists $b^*\in \mi{atoms}(\upsilon^*)\cup \mi{tcons}(\upsilon^*)\cup \mi{qatoms}(\upsilon^*)\subseteq 
                     \mi{dom}({\mc V}_{\alpha-1})\cap (\mi{atoms}(\mbb{S})\cup (\mi{tcons}(\mbb{S})\cap \overline{C}_{\mc L})\cup \mi{qatoms}(\mbb{S}))$ satisfying $\|b^*\|^{{\mf A}^*}\in (0,1)$.
We get two cases for $\left(\frac{\|\varepsilon_1^*\|^{{\mf A}^*}}
                                 {\|\varepsilon_2^*\|^{{\mf A}^*}}\right)^{\frac{1}{r^*}}\in [0,1)$.

Case 5.1.1.1:
$\left(\frac{\|\varepsilon_1^*\|^{{\mf A}^*}}
            {\|\varepsilon_2^*\|^{{\mf A}^*}}\right)^{\frac{1}{r^*}}=0$.
Then ${\mf A}^*\models \mbb{S}$,
$\mi{atoms}(\varepsilon_1^*)\cup \mi{qatoms}(\varepsilon_1^*), \mi{atoms}(\varepsilon_2^*)\cup \mi{qatoms}(\varepsilon_2^*)\subseteq \mi{dom}({\mc V}_{\alpha-1})$,
$\|\varepsilon_2^*\|^{{\mc V}_{\alpha-1}}, \|\varepsilon_2^*\|^{{\mf A}^*}\in (0,1]$,
$b^*\in \mi{atoms}(\upsilon^*)\cup \mi{tcons}(\upsilon^*)\cup \mi{qatoms}(\upsilon^*)\subseteq 
        \mi{dom}({\mc V}_{\alpha-1})\cap (\mi{atoms}(\mbb{S})\cup (\mi{tcons}(\mbb{S})\cap \overline{C}_{\mc L})\cup \mi{qatoms}(\mbb{S}))$,
$\|b^*\|^{{\mf A}^*}\in (0,1)$;
there exists $w_b^*\in \mbb{R}_0^+$ satisfying $\|\delta(\alpha-1)\|^{{\mf A}^*}=\left(\|b^*\|^{{\mf A}^*}\right)^{w_b^*}\in (0,1]$;
\begin{equation*}
\left(\frac{\|\varepsilon_1^*\|^{{\mf A}^*}}
           {\|\varepsilon_2^*\|^{{\mf A}^*}}\right)^{\frac{1}{r^*}}=0<\|\delta(\alpha-1)\|^{{\mf A}^*}=\left(\|b^*\|^{{\mf A}^*}\right)^{w_b^*}\in (0,1];
\end{equation*}
there exists $q_b^*\in \mbb{Q}^+$ satisfying $w_b^*<q_b^*$;
$(b^*)^{q_b^*}\in \mi{GConj}_{{\mc A}^\gu}^{{\mc L}\cup \tilde{\mbb{W}}^*}=\mi{GConj}_{\mc A}^{{\mc L}\cup \tilde{\mbb{W}}^*}$,
$\mi{atoms}((b^*)^{q_b^*})\cup \mi{qatoms}((b^*)^{q_b^*})=\mi{atoms}(b^*)\cup \mi{qatoms}(b^*)\subseteq \{b^*\}\subseteq \mi{dom}({\mc V}_{\alpha-1})$,
$\delta(\alpha-1)\in \mi{atoms}(\mbb{S})\cup \mi{qatoms}(\mbb{S})$,
$\delta(\alpha-1)\in \mi{GConj}_{{\mc A}^\gu}^{{\mc L}\cup \tilde{\mbb{W}}^*}$,
$\delta(\alpha-1)\not\in \mi{dom}({\mc V}_{\alpha-1})\supseteq \mi{atoms}(b^*)\cup \mi{qatoms}(b^*)$,
$\delta(\alpha-1)\neq b^*$,
$(\mi{atoms}(\delta(\alpha-1))\cup \mi{tcons}(\delta(\alpha-1))\cup \mi{qatoms}(\delta(\alpha-1)))\cap (\mi{atoms}((b^*)^{q_b^*})\cup \mi{tcons}((b^*)^{q_b^*})\cup \mi{qatoms}((b^*)^{q_b^*}))=
 \{\delta(\alpha-1)\}\cap \{b^*\}=\emptyset$,
$\delta(\alpha-1)\not\in \mi{tcons}(S)\cap \overline{C}_{\mc L}$,
$\delta(\alpha-1)\not\in \mi{GConj}_{\mi{tcons}(S)\cap \overline{C}_{\mc L}}^{\mc L}$;
by (\ref{eq8l}b) for $\delta(\alpha-1)$ and $(b^*)^{q_b^*}$, either $\delta(\alpha-1)\gleq (b^*)^{q_b^*}\in \mbb{S}$ or $(b^*)^{q_b^*}\gle \delta(\alpha-1)\in \mbb{S}$;
either ${\mf A}^*\models \delta(\alpha-1)\gleq (b^*)^{q_b^*}\in \mbb{S}$,
$\|\delta(\alpha-1)\gleq (b^*)^{q_b^*}\|^{{\mf A}^*}=\|\delta(\alpha-1)\|^{{\mf A}^*}\fleq \|(b^*)^{q_b^*}\|^{{\mf A}^*}=1$,
$\|\delta(\alpha-1)\|^{{\mf A}^*}=\left(\|b^*\|^{{\mf A}^*}\right)^{w_b^*}\leq \|(b^*)^{q_b^*}\|^{{\mf A}^*}=\left(\|b^*\|^{{\mf A}^*}\right)^{q_b^*}$,
$q_b^*\leq w_b^*$, which is a contradiction with $w_b^*<q_b^*$;
or $(b^*)^{q_b^*}\gle \delta(\alpha-1)\in \mbb{S}$;
$(b^*)^{q_b^*}\gle \delta(\alpha-1)\in \mbb{S}$,
$(b^*)^{q_b^*}\gle \delta(\alpha-1)\in \langle \mbb{S}\rangle$,
$\|(b^*)^{q_b^*}\|^{{\mc V}_{\alpha-1}}={\mc V}_{\alpha-1}(b^*)^{q_b^*}\in \mbb{D}_{\alpha-1}$,
$\|\upsilon^*\|^{{\mc V}_{\alpha-1}}\in (0,1)$,
${\mc V}_{\alpha-1}(b^*)\in (0,1]$;
either $\varepsilon_1^*=\gz$,
$0<{\mc V}_{\alpha-1}(b^*)^{q_b^*}\leq \bigfvee \mbb{D}_{\alpha-1}=\left(\frac{\|\varepsilon_1^*\|^{{\mc V}_{\alpha-1}}}
                                                                              {\|\varepsilon_2^*\|^{{\mc V}_{\alpha-1}}}\right)^{\frac{1}{r^*}}=
                                                                   \left(\frac{\|\gz\|^{{\mc V}_{\alpha-1}}}
                                                                              {\|\varepsilon_2^*\|^{{\mc V}_{\alpha-1}}}\right)^{\frac{1}{r^*}}=0$, which is a contradiction;
or $\varepsilon_1^*\in \mi{GConj}_{\mc A}^{{\mc L}\cup \tilde{\mbb{W}}^*}$,
$\frac{\|\varepsilon_1^*\|^{{\mf A}^*}}
      {\|\varepsilon_2^*\|^{{\mf A}^*}}=\left(\frac{\|\varepsilon_1^*\|^{{\mf A}^*}}
                                                   {\|\varepsilon_2^*\|^{{\mf A}^*}}\right)^{\frac{r^*}{r^*}}=0$,
$\|\varepsilon_1^*\|^{{\mf A}^*}=0$,
$\varepsilon_1^*\in \{\gz\}\cup \mi{GConj}_{\mc A}^{{\mc L}\cup \tilde{\mbb{W}}^*}$,
$\mi{atoms}(\varepsilon_1^*)\cup \mi{tcons}(\varepsilon_1^*)\cup \mi{qatoms}(\varepsilon_1^*)\subseteq {\mc A}=\mi{atoms}(\mbb{S})\cup \mi{tcons}(\mbb{S})\cup \mi{qatoms}(\mbb{S})$;
there exists $a^*\in \mi{atoms}(\varepsilon_1^*)\cup \mi{qatoms}(\varepsilon_1^*)\subseteq \mi{dom}({\mc V}_{\alpha-1})\cap (\mi{atoms}(\mbb{S})\cup \mi{qatoms}(\mbb{S}))$ satisfying $\|a^*\|^{{\mf A}^*}=0$;
by (\ref{eq8az}), either $a^*\geql \gz\in \mbb{S}$ or $\gz\gle a^*\in \mbb{S}$;
either $a^*\geql \gz\in \mbb{S}$,
$a^*\geql \gz\in \langle \mbb{S}\rangle$,
$a^*\in \mi{dom}({\mc V}_{\alpha-1})=\mi{tcons}(\mbb{S})\cup \delta[\alpha-1]$,
$a^*\in \delta[\alpha-1]$;
by (\ref{eq8f}f) for $\alpha-1<\xi\leq \omega$, ${\mc V}_{\alpha-1}(a^*)=0$;
$\|\varepsilon_1^*\|^{{\mc V}_{\alpha-1}}=0$,
$0<{\mc V}_{\alpha-1}(b^*)^{q_b^*}\leq \bigfvee \mbb{D}_{\alpha-1}=\left(\frac{\|\varepsilon_1^*\|^{{\mc V}_{\alpha-1}}}
                                                                              {\|\varepsilon_2^*\|^{{\mc V}_{\alpha-1}}}\right)^{\frac{1}{r^*}}=0$, which is a contradiction;
or ${\mf A}^*\models \gz\gle a^*\in \mbb{S}$,
$\|\gz\gle a^*\|^{{\mf A}^*}=\|\gz\|^{{\mf A}^*}\fle \|a^*\|^{{\mf A}^*}=1$,
$\|\gz\|^{{\mf A}^*}=0<\|a^*\|^{{\mf A}^*}=0$, which is a contradiction.

Case 5.1.1.2:
$\left(\frac{\|\varepsilon_1^*\|^{{\mf A}^*}}
            {\|\varepsilon_2^*\|^{{\mf A}^*}}\right)^{\frac{1}{r^*}}\in (0,1)$.
Then ${\mf A}^*\models \mbb{S}$,
$\mi{atoms}(\varepsilon_1^*)\cup \mi{qatoms}(\varepsilon_1^*), \mi{atoms}(\varepsilon_2^*)\cup \mi{qatoms}(\varepsilon_2^*)\subseteq \mi{dom}({\mc V}_{\alpha-1})$,
$\|\varepsilon_2^*\|^{{\mc V}_{\alpha-1}}, \left(\|\varepsilon_2^*\|^{{\mc V}_{\alpha-1}}\right)^{\frac{1}{r^*}}, 
 \|\varepsilon_2^*\|^{{\mf A}^*}, \left(\|\varepsilon_2^*\|^{{\mf A}^*}\right)^{\frac{1}{r^*}}\in (0,1]$,
$b^*\in \mi{atoms}(\upsilon^*)\cup \mi{tcons}(\upsilon^*)\cup \mi{qatoms}(\upsilon^*)\subseteq 
        \mi{dom}({\mc V}_{\alpha-1})\cap (\mi{atoms}(\mbb{S})\cup (\mi{tcons}(\mbb{S})\cap \overline{C}_{\mc L})\cup \mi{qatoms}(\mbb{S}))$,
$\|b^*\|^{{\mf A}^*}\in (0,1)$,
$\left(\frac{0}
            {\|\varepsilon_2^*\|^{{\mf A}^*}}\right)^{\frac{1}{r^*}}=0<\left(\frac{\|\varepsilon_1^*\|^{{\mf A}^*}}
                                                                                  {\|\varepsilon_2^*\|^{{\mf A}^*}}\right)^{\frac{1}{r^*}}\in (0,1)$,
$\|\varepsilon_1^*\|^{{\mf A}^*}\in [0,1)$,
$\|\varepsilon_1^*\|^{{\mf A}^*}\in (0,1)$;
there exists $v_b^*\in \mbb{R}^+$ satisfying $\left(\frac{\|\varepsilon_1^*\|^{{\mf A}^*}}
                                                         {\|\varepsilon_2^*\|^{{\mf A}^*}}\right)^{\frac{1}{r^*}}=\left(\|b^*\|^{{\mf A}^*}\right)^{v_b^*}\in (0,1)$;
there exists $w_b^*\in \mbb{R}_0^+$ satisfying $\|\delta(\alpha-1)\|^{{\mf A}^*}=\left(\|b^*\|^{{\mf A}^*}\right)^{w_b^*}\in (0,1]$;
$\|\varepsilon_1^*\|^{{\mf A}^*}<\|\varepsilon_2^*\|^{{\mf A}^*}\fswedge \left(\|\delta(\alpha-1)\|^{{\mf A}^*}\right)^{r^*}$,
\begin{equation*}
\frac{\left(\|\varepsilon_1^*\|^{{\mf A}^*}\right)^{\frac{1}{r^*}}}
     {\left(\|\varepsilon_2^*\|^{{\mf A}^*}\right)^{\frac{1}{r^*}}}=\left(\frac{\|\varepsilon_1^*\|^{{\mf A}^*}}
                                                                               {\|\varepsilon_2^*\|^{{\mf A}^*}}\right)^{\frac{1}{r^*}}=\left(\|b^*\|^{{\mf A}^*}\right)^{v_b^*}<
\|\delta(\alpha-1)\|^{{\mf A}^*}=\left(\|\delta(\alpha-1)\|^{{\mf A}^*}\right)^{\frac{r^*}{r^*}}=\left(\|b^*\|^{{\mf A}^*}\right)^{w_b^*},
\end{equation*}
$w_b^*<v_b^*$;
there exists $q_b^*\in \mbb{Q}^+$ satisfying $w_b^*<q_b^*<v_b^*$;
$(b^*)^{q_b^*}\in \mi{GConj}_{{\mc A}^\gu}^{{\mc L}\cup \tilde{\mbb{W}}^*}=\mi{GConj}_{\mc A}^{{\mc L}\cup \tilde{\mbb{W}}^*}$,
$\mi{atoms}((b^*)^{q_b^*})\cup \mi{qatoms}((b^*)^{q_b^*})=\mi{atoms}(b^*)\cup \mi{qatoms}(b^*)\subseteq \{b^*\}\subseteq \mi{dom}({\mc V}_{\alpha-1})$,
$\delta(\alpha-1)\in \mi{atoms}(\mbb{S})\cup \mi{qatoms}(\mbb{S})$,
$\delta(\alpha-1)\in \mi{GConj}_{{\mc A}^\gu}^{{\mc L}\cup \tilde{\mbb{W}}^*}$,
$\delta(\alpha-1)\not\in \mi{dom}({\mc V}_{\alpha-1})\supseteq \mi{atoms}(b^*)\cup \mi{qatoms}(b^*)$,
$\delta(\alpha-1)\neq b^*$,
$(\mi{atoms}(\delta(\alpha-1))\cup \mi{tcons}(\delta(\alpha-1))\cup \mi{qatoms}(\delta(\alpha-1)))\cap (\mi{atoms}((b^*)^{q_b^*})\cup \mi{tcons}((b^*)^{q_b^*})\cup \mi{qatoms}((b^*)^{q_b^*}))=
 \{\delta(\alpha-1)\}\cap \{b^*\}=\emptyset$,
$\delta(\alpha-1)\not\in \mi{tcons}(S)\cap \overline{C}_{\mc L}$,
$\delta(\alpha-1)\not\in \mi{GConj}_{\mi{tcons}(S)\cap \overline{C}_{\mc L}}^{\mc L}$;
by (\ref{eq8l}b) for $\delta(\alpha-1)$ and $(b^*)^{q_b^*}$, either $\delta(\alpha-1)\gleq (b^*)^{q_b^*}\in \mbb{S}$ or $(b^*)^{q_b^*}\gle \delta(\alpha-1)\in \mbb{S}$;
either ${\mf A}^*\models \delta(\alpha-1)\gleq (b^*)^{q_b^*}\in \mbb{S}$,
$\|\delta(\alpha-1)\gleq (b^*)^{q_b^*}\|^{{\mf A}^*}=\|\delta(\alpha-1)\|^{{\mf A}^*}\fleq \|(b^*)^{q_b^*}\|^{{\mf A}^*}=1$,
$\|\delta(\alpha-1)\|^{{\mf A}^*}=\left(\|b^*\|^{{\mf A}^*}\right)^{w_b^*}\leq \|(b^*)^{q_b^*}\|^{{\mf A}^*}=\left(\|b^*\|^{{\mf A}^*}\right)^{q_b^*}$,
$q_b^*\leq w_b^*$, which is a contradiction with $w_b^*<q_b^*$;
or $(b^*)^{q_b^*}\gle \delta(\alpha-1)\in \mbb{S}$;
$(b^*)^{q_b^*}\gle \delta(\alpha-1)\in \mbb{S}$,
$(b^*)^{q_b^*}\gle \delta(\alpha-1)\in \langle \mbb{S}\rangle$,
$\|(b^*)^{q_b^*}\|^{{\mc V}_{\alpha-1}}={\mc V}_{\alpha-1}(b^*)^{q_b^*}\in \mbb{D}_{\alpha-1}$,
$\|\upsilon^*\|^{{\mc V}_{\alpha-1}}\in (0,1)$,
${\mc V}_{\alpha-1}(b^*)\in (0,1]$,
$0<{\mc V}_{\alpha-1}(b^*)^{q_b^*}\leq \bigfvee \mbb{D}_{\alpha-1}=\left(\frac{\|\varepsilon_1^*\|^{{\mc V}_{\alpha-1}}}
                                                                              {\|\varepsilon_2^*\|^{{\mc V}_{\alpha-1}}}\right)^{\frac{1}{r^*}}\in [0,1)$,
$\left(\frac{\|\gz\|^{{\mc V}_{\alpha-1}}}
            {\|\varepsilon_2^*\|^{{\mc V}_{\alpha-1}}}\right)^{\frac{1}{r^*}}=\left(\frac{0}
                                                                                         {\|\varepsilon_2^*\|^{{\mc V}_{\alpha-1}}}\right)^{\frac{1}{r^*}}=0<
 \left(\frac{\|\varepsilon_1^*\|^{{\mc V}_{\alpha-1}}}
            {\|\varepsilon_2^*\|^{{\mc V}_{\alpha-1}}}\right)^{\frac{1}{r^*}}\in (0,1)$,
$\varepsilon_1^*\neq \gz$,
$\|\varepsilon_1^*\|^{{\mc V}_{\alpha-1}}\in [0,1)$,
$\|\varepsilon_1^*\|^{{\mc V}_{\alpha-1}}\in (0,1)$,
$\varepsilon_1^*\in \mi{GConj}_{{\mc A}^\gu}^{{\mc L}\cup \tilde{\mbb{W}}^*}=\mi{GConj}_{\mc A}^{{\mc L}\cup \tilde{\mbb{W}}^*}$,
$\varepsilon_2^*\in \{\gu\}\cup \mi{GConj}_{{\mc A}^\gu}^{{\mc L}\cup \tilde{\mbb{W}}^*}=\{\gu\}\cup \mi{GConj}_{\mc A}^{{\mc L}\cup \tilde{\mbb{W}}^*}$,
$\mi{atoms}(\varepsilon_1^*)\cup \mi{tcons}(\varepsilon_1^*)\cup \mi{qatoms}(\varepsilon_1^*),
 \mi{atoms}(\varepsilon_2^*)\cup \mi{tcons}(\varepsilon_2^*)\cup \mi{qatoms}(\varepsilon_2^*)\subseteq {\mc A}^\gu=\mi{atoms}(\mbb{S})\cup \{\gu\}\cup (\mi{tcons}(\mbb{S})\cap \overline{C}_{\mc L})\cup \mi{qatoms}(\mbb{S})$;
for all $a\in \mi{atoms}(\varepsilon_1^*)\cup \mi{qatoms}(\varepsilon_1^*)\cup \mi{atoms}(\varepsilon_2^*)\cup \mi{qatoms}(\varepsilon_2^*)\subseteq \mi{atoms}(\mbb{S})\cup \mi{qatoms}(\mbb{S}))$,
$\|a\|^{{\mf A}^*}\in (0,1]$;
by (\ref{eq8az}), either $a\geql \gz\in \mbb{S}$ or $\gz\gle a\in \mbb{S}$;
either $a\geql \gz\in \mbb{S}$,
$\|a\geql \gz\|^{{\mf A}^*}=\|a\|^{{\mf A}^*}\feql \|\gz\|^{{\mf A}^*}=1$,
$\|a\|^{{\mf A}^*}=\|\gz\|^{{\mf A}^*}=0$, which is a contradiction with $\|a\|^{{\mf A}^*}\in (0,1]$;
or $\gz\gle a\in \mbb{S}$;
$\gz\gle a\in \mbb{S}$;
$\{\gz\gle a \,|\, a\in \mi{atoms}(\varepsilon_1^*)\cup \mi{qatoms}(\varepsilon_1^*)\cup \mi{atoms}(\varepsilon_2^*)\cup \mi{qatoms}(\varepsilon_2^*)\}\subseteq \mbb{S}$,
\begin{equation*}
\frac{\left(\|\varepsilon_1^*\|^{{\mf A}^*}\right)^{\frac{1}{r^*}}}
     {\left(\|\varepsilon_2^*\|^{{\mf A}^*}\right)^{\frac{1}{r^*}}}=\left(\frac{\|\varepsilon_1^*\|^{{\mf A}^*}}
                                                                               {\|\varepsilon_2^*\|^{{\mf A}^*}}\right)^{\frac{1}{r^*}}=\left(\|b^*\|^{{\mf A}^*}\right)^{v_b^*}<
\|(b^*)^{q_b^*}\|^{{\mf A}^*}=\left(\|b^*\|^{{\mf A}^*}\right)^{q_b^*},
\end{equation*}
$(\varepsilon_1^*)^{\frac{1}{r^*}}\gle ((\varepsilon_2^*)^{\frac{1}{r^*}}\mult (b^*)^{q_b^*})\overset{\text{(\ref{eq7i})}}{=\!\!=}
 (\mi{reduced}^-((\varepsilon_1^*)^{\frac{1}{r^*}}\gle ((\varepsilon_2^*)^{\frac{1}{r^*}}\mult (b^*)^{q_b^*}))\mult \varepsilon')\gle
 (\mi{reduced}^+((\varepsilon_1^*)^{\frac{1}{r^*}}\gle ((\varepsilon_2^*)^{\frac{1}{r^*}}\mult (b^*)^{q_b^*}))\mult \varepsilon')$,
$\mi{reduced}^-((\varepsilon_1^*)^{\frac{1}{r^*}}\gle ((\varepsilon_2^*)^{\frac{1}{r^*}}\mult (b^*)^{q_b^*})),
 \mi{reduced}^+((\varepsilon_1^*)^{\frac{1}{r^*}}\gle ((\varepsilon_2^*)^{\frac{1}{r^*}}\mult (b^*)^{q_b^*})),
 \varepsilon'\in \{\gu\}\cup \mi{GConj}_{{\mc A}^\gu}^{{\mc L}\cup \tilde{\mbb{W}}^*}$,
$(\varepsilon_1^*)^{\frac{1}{r^*}}=\mi{reduced}^-((\varepsilon_1^*)^{\frac{1}{r^*}}\gle ((\varepsilon_2^*)^{\frac{1}{r^*}}\mult (b^*)^{q_b^*}))\mult \varepsilon'$,
$(\varepsilon_2^*)^{\frac{1}{r^*}}\mult (b^*)^{q_b^*}=\mi{reduced}^+((\varepsilon_1^*)^{\frac{1}{r^*}}\gle ((\varepsilon_2^*)^{\frac{1}{r^*}}\mult (b^*)^{q_b^*}))\mult \varepsilon'$,
\begin{alignat*}{1}
& \|(\varepsilon_1^*)^{\frac{1}{r^*}}\|^{{\mf A}^*}=\left(\|\varepsilon_1^*\|^{{\mf A}^*}\right)^{\frac{1}{r^*}}=
  \|\mi{reduced}^-((\varepsilon_1^*)^{\frac{1}{r^*}}\gle ((\varepsilon_2^*)^{\frac{1}{r^*}}\mult (b^*)^{q_b^*}))\mult \varepsilon'\|^{{\mf A}^*}= \\
& \|\mi{reduced}^-((\varepsilon_1^*)^{\frac{1}{r^*}}\gle ((\varepsilon_2^*)^{\frac{1}{r^*}}\mult (b^*)^{q_b^*}))\|^{{\mf A}^*}\fswedge \|\varepsilon'\|^{{\mf A}^*}< \\
& \|(\varepsilon_2^*)^{\frac{1}{r^*}}\mult (b^*)^{q_b^*}\|^{{\mf A}^*}=\left(\|\varepsilon_2^*\|^{{\mf A}^*}\right)^{\frac{1}{r^*}}\fswedge \left(\|b^*\|^{{\mf A}^*}\right)^{q_b^*}= \\
& \|\mi{reduced}^+((\varepsilon_1^*)^{\frac{1}{r^*}}\gle ((\varepsilon_2^*)^{\frac{1}{r^*}}\mult (b^*)^{q_b^*}))\mult \varepsilon'\|^{{\mf A}^*}= \\
& \|\mi{reduced}^+((\varepsilon_1^*)^{\frac{1}{r^*}}\gle ((\varepsilon_2^*)^{\frac{1}{r^*}}\mult (b^*)^{q_b^*}))\|^{{\mf A}^*}\fswedge \|\varepsilon'\|^{{\mf A}^*},
\end{alignat*}
$\|\varepsilon'\|^{{\mf A}^*}\in (0,1]$,
$\|\mi{reduced}^-((\varepsilon_1^*)^{\frac{1}{r^*}}\gle ((\varepsilon_2^*)^{\frac{1}{r^*}}\mult (b^*)^{q_b^*}))\|^{{\mf A}^*}<
 \|\mi{reduced}^+((\varepsilon_1^*)^{\frac{1}{r^*}}\gle ((\varepsilon_2^*)^{\frac{1}{r^*}}\mult (b^*)^{q_b^*}))\|^{{\mf A}^*}\leq \|\gu\|^{{\mf A}^*}=1$,
$\mi{reduced}^-((\varepsilon_1^*)^{\frac{1}{r^*}}\gle ((\varepsilon_2^*)^{\frac{1}{r^*}}\mult (b^*)^{q_b^*}))\neq \gu$,
$\mi{reduced}^-((\varepsilon_1^*)^{\frac{1}{r^*}}\gle ((\varepsilon_2^*)^{\frac{1}{r^*}}\mult (b^*)^{q_b^*}))\in \mi{GConj}_{{\mc A}^\gu}^{{\mc L}\cup \tilde{\mbb{W}}^*}$,
$\mi{reduced}^-((\varepsilon_1^*)^{\frac{1}{r^*}}\gle ((\varepsilon_2^*)^{\frac{1}{r^*}}\mult (b^*)^{q_b^*})), \mi{reduced}^+((\varepsilon_1^*)^{\frac{1}{r^*}}\gle ((\varepsilon_2^*)^{\frac{1}{r^*}}\mult (b^*)^{q_b^*}))\neq \gz$,
$\mi{reduced}((\varepsilon_1^*)^{\frac{1}{r^*}}\gle ((\varepsilon_2^*)^{\frac{1}{r^*}}\mult (b^*)^{q_b^*}))=
 \mi{reduced}^-((\varepsilon_1^*)^{\frac{1}{r^*}}\gle ((\varepsilon_2^*)^{\frac{1}{r^*}}\mult (b^*)^{q_b^*}))\gle \mi{reduced}^+((\varepsilon_1^*)^{\frac{1}{r^*}}\gle ((\varepsilon_2^*)^{\frac{1}{r^*}}\mult (b^*)^{q_b^*}))$,
$\mi{atoms}(\mi{reduced}^-((\varepsilon_1^*)^{\frac{1}{r^*}}\gle ((\varepsilon_2^*)^{\frac{1}{r^*}}\mult (b^*)^{q_b^*})))\cup 
 \mi{tcons}(\mi{reduced}^-((\varepsilon_1^*)^{\frac{1}{r^*}}\gle ((\varepsilon_2^*)^{\frac{1}{r^*}}\mult (b^*)^{q_b^*})))\cup 
 \mi{qatoms}(\mi{reduced}^-((\varepsilon_1^*)^{\frac{1}{r^*}}\gle ((\varepsilon_2^*)^{\frac{1}{r^*}}\mult (b^*)^{q_b^*}))), 
 \mi{atoms}(\mi{reduced}^+((\varepsilon_1^*)^{\frac{1}{r^*}}\gle ((\varepsilon_2^*)^{\frac{1}{r^*}}\mult (b^*)^{q_b^*})))\cup 
 \mi{tcons}(\mi{reduced}^+((\varepsilon_1^*)^{\frac{1}{r^*}}\gle ((\varepsilon_2^*)^{\frac{1}{r^*}}\mult (b^*)^{q_b^*})))\cup                                                              \linebreak[4]
 \mi{qatoms}(\mi{reduced}^+((\varepsilon_1^*)^{\frac{1}{r^*}}\gle ((\varepsilon_2^*)^{\frac{1}{r^*}}\mult (b^*)^{q_b^*})))\subseteq 
 {\mc A}^\gu=\mi{atoms}(\mbb{S})\cup \{\gu\}\cup (\mi{tcons}(\mbb{S})\cap \overline{C}_{\mc L})\cup \mi{qatoms}(\mbb{S})$,
$\mi{tcons}(\mi{reduced}^-((\varepsilon_1^*)^{\frac{1}{r^*}}\gle ((\varepsilon_2^*)^{\frac{1}{r^*}}\mult (b^*)^{q_b^*})))\subseteq \overline{C}_{\mc L}$,
$\mi{tcons}(\mi{reduced}^+((\varepsilon_1^*)^{\frac{1}{r^*}}\gle ((\varepsilon_2^*)^{\frac{1}{r^*}}\mult (b^*)^{q_b^*})))\subseteq \{\gu\}\cup \overline{C}_{\mc L}$,
$\mi{tcons}(\mi{reduced}^-((\varepsilon_1^*)^{\frac{1}{r^*}}\gle ((\varepsilon_2^*)^{\frac{1}{r^*}}\mult (b^*)^{q_b^*})))\cap
 \mi{tcons}(\mi{reduced}^+((\varepsilon_1^*)^{\frac{1}{r^*}}\gle ((\varepsilon_2^*)^{\frac{1}{r^*}}\mult (b^*)^{q_b^*})))=
 (\mi{tcons}(\mi{reduced}^-((\varepsilon_1^*)^{\frac{1}{r^*}}                                                                                                                              \linebreak[4]
                                                             \gle ((\varepsilon_2^*)^{\frac{1}{r^*}}\mult (b^*)^{q_b^*})))\cap \overline{C}_{\mc L})\cap 
 (\mi{tcons}(\mi{reduced}^+((\varepsilon_1^*)^{\frac{1}{r^*}}\gle ((\varepsilon_2^*)^{\frac{1}{r^*}}\mult (b^*)^{q_b^*})))\cap (\{\gu\}\cup \overline{C}_{\mc L}))=
 (\mi{tcons}(\mi{reduced}^-((\varepsilon_1^*)^{\frac{1}{r^*}}\gle ((\varepsilon_2^*)^{\frac{1}{r^*}}\mult (b^*)^{q_b^*})))\cap \overline{C}_{\mc L})\cap 
 (\mi{tcons}(\mi{reduced}^+((\varepsilon_1^*)^{\frac{1}{r^*}}\gle ((\varepsilon_2^*)^{\frac{1}{r^*}}\mult (b^*)^{q_b^*})))\cap \overline{C}_{\mc L})$,
$(\mi{atoms}(\mi{reduced}^-((\varepsilon_1^*)^{\frac{1}{r^*}}\gle ((\varepsilon_2^*)^{\frac{1}{r^*}}\mult (b^*)^{q_b^*})))\cup 
  \mi{tcons}(\mi{reduced}^-((\varepsilon_1^*)^{\frac{1}{r^*}}\gle ((\varepsilon_2^*)^{\frac{1}{r^*}}\mult (b^*)^{q_b^*})))\cup 
  \mi{qatoms}(\mi{reduced}^-((\varepsilon_1^*)^{\frac{1}{r^*}}\gle ((\varepsilon_2^*)^{\frac{1}{r^*}}\mult (b^*)^{q_b^*}))))\cap
 (\mi{atoms}(\mi{reduced}^+((\varepsilon_1^*)^{\frac{1}{r^*}}\gle ((\varepsilon_2^*)^{\frac{1}{r^*}}\mult (b^*)^{q_b^*})))\cup 
  \mi{tcons}(\mi{reduced}^+((\varepsilon_1^*)^{\frac{1}{r^*}}\gle ((\varepsilon_2^*)^{\frac{1}{r^*}}\mult (b^*)^{q_b^*})))\cup 
  \mi{qatoms}(\mi{reduced}^+((\varepsilon_1^*)^{\frac{1}{r^*}}\gle ((\varepsilon_2^*)^{\frac{1}{r^*}}\mult (b^*)^{q_b^*}))))=
 (\mi{atoms}(\mi{reduced}^-((\varepsilon_1^*)^{\frac{1}{r^*}}\gle ((\varepsilon_2^*)^{\frac{1}{r^*}}\mult (b^*)^{q_b^*})))\cup 
  (\mi{tcons}(\mi{reduced}^-(                                                                                                                                                              \linebreak[4]
                             (\varepsilon_1^*)^{\frac{1}{r^*}}\gle ((\varepsilon_2^*)^{\frac{1}{r^*}}\mult (b^*)^{q_b^*}))\cap \overline{C}_{\mc L})\cup 
  \mi{qatoms}(\mi{reduced}^-((\varepsilon_1^*)^{\frac{1}{r^*}}\gle ((\varepsilon_2^*)^{\frac{1}{r^*}}\mult (b^*)^{q_b^*}))))\cap
 (\mi{atoms}(\mi{reduced}^+((\varepsilon_1^*)^{\frac{1}{r^*}}\gle ((\varepsilon_2^*)^{\frac{1}{r^*}}\mult (b^*)^{q_b^*})))\cup 
  (\mi{tcons}(\mi{reduced}^+((\varepsilon_1^*)^{\frac{1}{r^*}}\gle ((\varepsilon_2^*)^{\frac{1}{r^*}}\mult (b^*)^{q_b^*}))\cap \overline{C}_{\mc L})\cup 
  \mi{qatoms}(\mi{reduced}^+((\varepsilon_1^*)^{\frac{1}{r^*}}\gle ((\varepsilon_2^*)^{\frac{1}{r^*}}\mult (b^*)^{q_b^*}))))\overset{\text{(\ref{eq7gg})}}{=\!\!=} \emptyset$,
either $\{\mi{reduced}^-((\varepsilon_1^*)^{\frac{1}{r^*}}\gle ((\varepsilon_2^*)^{\frac{1}{r^*}}\mult (b^*)^{q_b^*})),\mi{reduced}^+((\varepsilon_1^*)^{\frac{1}{r^*}}\gle ((\varepsilon_2^*)^{\frac{1}{r^*}}\mult (b^*)^{q_b^*}))\}\subseteq \mi{GConj}_{\mi{tcons}(S)\cap \overline{C}_{\mc L}}^{\mc L}$
or $\{\mi{reduced}^-((\varepsilon_1^*)^{\frac{1}{r^*}}\gle ((\varepsilon_2^*)^{\frac{1}{r^*}}\mult (b^*)^{q_b^*})),\mi{reduced}^+((\varepsilon_1^*)^{\frac{1}{r^*}}\gle ((\varepsilon_2^*)^{\frac{1}{r^*}}\mult (b^*)^{q_b^*}))\}\not\subseteq \mi{GConj}_{\mi{tcons}(S)\cap \overline{C}_{\mc L}}^{\mc L}$;
either $\{\mi{reduced}^-((\varepsilon_1^*)^{\frac{1}{r^*}}\gle ((\varepsilon_2^*)^{\frac{1}{r^*}}\mult (b^*)^{q_b^*})),\mi{reduced}^+((\varepsilon_1^*)^{\frac{1}{r^*}}\gle ((\varepsilon_2^*)^{\frac{1}{r^*}}\mult (b^*)^{q_b^*}))\}\subseteq \mi{GConj}_{\mi{tcons}(S)\cap \overline{C}_{\mc L}}^{\mc L}$;
by (\ref{eq8l}a) for $\mi{reduced}^+((\varepsilon_1^*)^{\frac{1}{r^*}}\gle ((\varepsilon_2^*)^{\frac{1}{r^*}}\mult (b^*)^{q_b^*}))$ and $\mi{reduced}^-((\varepsilon_1^*)^{\frac{1}{r^*}}\gle ((\varepsilon_2^*)^{\frac{1}{r^*}}\mult (b^*)^{q_b^*}))$,
either $\mi{reduced}^+((\varepsilon_1^*)^{\frac{1}{r^*}}\gle ((\varepsilon_2^*)^{\frac{1}{r^*}}\mult (b^*)^{q_b^*}))\gle \mi{reduced}^-((\varepsilon_1^*)^{\frac{1}{r^*}}\gle ((\varepsilon_2^*)^{\frac{1}{r^*}}\mult (b^*)^{q_b^*}))\in \mbb{S}$ 
or $\mi{reduced}^+((\varepsilon_1^*)^{\frac{1}{r^*}}\gle ((\varepsilon_2^*)^{\frac{1}{r^*}}\mult (b^*)^{q_b^*}))\geql \mi{reduced}^-((\varepsilon_1^*)^{\frac{1}{r^*}}\gle ((\varepsilon_2^*)^{\frac{1}{r^*}}\mult (b^*)^{q_b^*}))\in \mbb{S}$
or $\mi{reduced}^-((\varepsilon_1^*)^{\frac{1}{r^*}}\gle ((\varepsilon_2^*)^{\frac{1}{r^*}}\mult (b^*)^{q_b^*}))\gle \mi{reduced}^+((\varepsilon_1^*)^{\frac{1}{r^*}}\gle ((\varepsilon_2^*)^{\frac{1}{r^*}}\mult (b^*)^{q_b^*}))\in \mbb{S}$;
either ${\mf A}^*\models \mi{reduced}^+((\varepsilon_1^*)^{\frac{1}{r^*}}\gle ((\varepsilon_2^*)^{\frac{1}{r^*}}\mult (b^*)^{q_b^*}))\gle
                         \mi{reduced}^-((\varepsilon_1^*)^{\frac{1}{r^*}}\gle ((\varepsilon_2^*)^{\frac{1}{r^*}}\mult (b^*)^{q_b^*}))\in \mbb{S}$,
$\|\mi{reduced}^+((\varepsilon_1^*)^{\frac{1}{r^*}}\gle ((\varepsilon_2^*)^{\frac{1}{r^*}}\mult (b^*)^{q_b^*}))\gle
   \mi{reduced}^-((\varepsilon_1^*)^{\frac{1}{r^*}}\gle ((\varepsilon_2^*)^{\frac{1}{r^*}}\mult (b^*)^{q_b^*}))\|^{{\mf A}^*}=
 \|\mi{reduced}^+((\varepsilon_1^*)^{\frac{1}{r^*}}\gle ((\varepsilon_2^*)^{\frac{1}{r^*}}\mult (b^*)^{q_b^*}))\|^{{\mf A}^*}\fle
 \|\mi{reduced}^-((\varepsilon_1^*)^{\frac{1}{r^*}}\gle ((\varepsilon_2^*)^{\frac{1}{r^*}}\mult (b^*)^{q_b^*}))\|^{{\mf A}^*}=1$,
$\|\mi{reduced}^+((\varepsilon_1^*)^{\frac{1}{r^*}}\gle ((\varepsilon_2^*)^{\frac{1}{r^*}}\mult (b^*)^{q_b^*}))\|^{{\mf A}^*}<
 \|\mi{reduced}^-((\varepsilon_1^*)^{\frac{1}{r^*}}\gle ((\varepsilon_2^*)^{\frac{1}{r^*}}\mult (b^*)^{q_b^*}))\|^{{\mf A}^*}$,
which is a contradiction with $\|\mi{reduced}^-((\varepsilon_1^*)^{\frac{1}{r^*}}\gle ((\varepsilon_2^*)^{\frac{1}{r^*}}\mult (b^*)^{q_b^*}))\|^{{\mf A}^*}<
                               \|\mi{reduced}^+((\varepsilon_1^*)^{\frac{1}{r^*}}\gle ((\varepsilon_2^*)^{\frac{1}{r^*}}\mult (b^*)^{q_b^*}))\|^{{\mf A}^*}$;
or ${\mf A}^*\models \mi{reduced}^+((\varepsilon_1^*)^{\frac{1}{r^*}}\gle ((\varepsilon_2^*)^{\frac{1}{r^*}}\mult (b^*)^{q_b^*}))\geql
                     \mi{reduced}^-((\varepsilon_1^*)^{\frac{1}{r^*}}\gle ((\varepsilon_2^*)^{\frac{1}{r^*}}\mult (b^*)^{q_b^*}))\in \mbb{S}$,
$\|\mi{reduced}^+((\varepsilon_1^*)^{\frac{1}{r^*}}\gle ((\varepsilon_2^*)^{\frac{1}{r^*}}\mult (b^*)^{q_b^*}))\geql
   \mi{reduced}^-((\varepsilon_1^*)^{\frac{1}{r^*}}\gle ((\varepsilon_2^*)^{\frac{1}{r^*}}\mult (b^*)^{q_b^*}))\|^{{\mf A}^*}=
 \|\mi{reduced}^+((\varepsilon_1^*)^{\frac{1}{r^*}}\gle ((\varepsilon_2^*)^{\frac{1}{r^*}}\mult (b^*)^{q_b^*}))\|^{{\mf A}^*}\feql
 \|\mi{reduced}^-((\varepsilon_1^*)^{\frac{1}{r^*}}\gle ((\varepsilon_2^*)^{\frac{1}{r^*}}\mult (b^*)^{q_b^*}))\|^{{\mf A}^*}=1$,
$\|\mi{reduced}^+((\varepsilon_1^*)^{\frac{1}{r^*}}\gle ((\varepsilon_2^*)^{\frac{1}{r^*}}\mult (b^*)^{q_b^*}))\|^{{\mf A}^*}=
 \|\mi{reduced}^-((\varepsilon_1^*)^{\frac{1}{r^*}}\gle ((\varepsilon_2^*)^{\frac{1}{r^*}}\mult (b^*)^{q_b^*}))\|^{{\mf A}^*}$,
which is a contradiction with $\|\mi{reduced}^-((\varepsilon_1^*)^{\frac{1}{r^*}}\gle ((\varepsilon_2^*)^{\frac{1}{r^*}}\mult (b^*)^{q_b^*}))\|^{{\mf A}^*}<
                               \|\mi{reduced}^+((\varepsilon_1^*)^{\frac{1}{r^*}}\gle ((\varepsilon_2^*)^{\frac{1}{r^*}}\mult (b^*)^{q_b^*}))\|^{{\mf A}^*}$;
or $\mi{reduced}^-((\varepsilon_1^*)^{\frac{1}{r^*}}\gle ((\varepsilon_2^*)^{\frac{1}{r^*}}\mult (b^*)^{q_b^*}))\gle
    \mi{reduced}^+((\varepsilon_1^*)^{\frac{1}{r^*}}\gle ((\varepsilon_2^*)^{\frac{1}{r^*}}\mult (b^*)^{q_b^*}))\in \mbb{S}$;
$\mi{reduced}^-((\varepsilon_1^*)^{\frac{1}{r^*}}\gle ((\varepsilon_2^*)^{\frac{1}{r^*}}\mult (b^*)^{q_b^*}))\gle
 \mi{reduced}^+((\varepsilon_1^*)^{\frac{1}{r^*}}\gle ((\varepsilon_2^*)^{\frac{1}{r^*}}\mult (b^*)^{q_b^*}))\in \mbb{S}$;
or $\{\mi{reduced}^-((\varepsilon_1^*)^{\frac{1}{r^*}}\gle ((\varepsilon_2^*)^{\frac{1}{r^*}}\mult (b^*)^{q_b^*})),\mi{reduced}^+((\varepsilon_1^*)^{\frac{1}{r^*}}\gle ((\varepsilon_2^*)^{\frac{1}{r^*}}\mult (b^*)^{q_b^*}))\}\not\subseteq \mi{GConj}_{\mi{tcons}(S)\cap \overline{C}_{\mc L}}^{\mc L}$;
by (\ref{eq8l}b) for $\mi{reduced}^+((\varepsilon_1^*)^{\frac{1}{r^*}}\gle ((\varepsilon_2^*)^{\frac{1}{r^*}}\mult (b^*)^{q_b^*}))$ and $\mi{reduced}^-((\varepsilon_1^*)^{\frac{1}{r^*}}\gle ((\varepsilon_2^*)^{\frac{1}{r^*}}\mult (b^*)^{q_b^*}))$,
either $\mi{reduced}^+((\varepsilon_1^*)^{\frac{1}{r^*}}\gle ((\varepsilon_2^*)^{\frac{1}{r^*}}\mult (b^*)^{q_b^*}))\gleq \mi{reduced}^-((\varepsilon_1^*)^{\frac{1}{r^*}}\gle ((\varepsilon_2^*)^{\frac{1}{r^*}}\mult (b^*)^{q_b^*}))\in \mbb{S}$ 
or $\mi{reduced}^-((\varepsilon_1^*)^{\frac{1}{r^*}}\gle ((\varepsilon_2^*)^{\frac{1}{r^*}}\mult (b^*)^{q_b^*}))\gle \mi{reduced}^+((\varepsilon_1^*)^{\frac{1}{r^*}}\gle ((\varepsilon_2^*)^{\frac{1}{r^*}}\mult (b^*)^{q_b^*}))\in \mbb{S}$; 
either ${\mf A}^*\models \mi{reduced}^+((\varepsilon_1^*)^{\frac{1}{r^*}}\gle ((\varepsilon_2^*)^{\frac{1}{r^*}}\mult (b^*)^{q_b^*}))\gleq
                         \mi{reduced}^-((\varepsilon_1^*)^{\frac{1}{r^*}}\gle ((\varepsilon_2^*)^{\frac{1}{r^*}}\mult (b^*)^{q_b^*}))\in \mbb{S}$,
$\|\mi{reduced}^+((\varepsilon_1^*)^{\frac{1}{r^*}}\gle ((\varepsilon_2^*)^{\frac{1}{r^*}}\mult (b^*)^{q_b^*}))\gleq
   \mi{reduced}^-((\varepsilon_1^*)^{\frac{1}{r^*}}\gle ((\varepsilon_2^*)^{\frac{1}{r^*}}\mult (b^*)^{q_b^*}))\|^{{\mf A}^*}=
 \|\mi{reduced}^+((\varepsilon_1^*)^{\frac{1}{r^*}}\gle ((\varepsilon_2^*)^{\frac{1}{r^*}}\mult (b^*)^{q_b^*}))\|^{{\mf A}^*}\fleq
 \|\mi{reduced}^-((\varepsilon_1^*)^{\frac{1}{r^*}}\gle ((\varepsilon_2^*)^{\frac{1}{r^*}}\mult (b^*)^{q_b^*}))\|^{{\mf A}^*}=1$,
$\|\mi{reduced}^+((\varepsilon_1^*)^{\frac{1}{r^*}}\gle ((\varepsilon_2^*)^{\frac{1}{r^*}}\mult (b^*)^{q_b^*}))\|^{{\mf A}^*}\leq
 \|\mi{reduced}^-((\varepsilon_1^*)^{\frac{1}{r^*}}\gle ((\varepsilon_2^*)^{\frac{1}{r^*}}\mult (b^*)^{q_b^*}))\|^{{\mf A}^*}$,
which is a contradiction with $\|\mi{reduced}^-((\varepsilon_1^*)^{\frac{1}{r^*}}\gle ((\varepsilon_2^*)^{\frac{1}{r^*}}\mult (b^*)^{q_b^*}))\|^{{\mf A}^*}<
                               \|\mi{reduced}^+((\varepsilon_1^*)^{\frac{1}{r^*}}\gle ((\varepsilon_2^*)^{\frac{1}{r^*}}\mult (b^*)^{q_b^*}))\|^{{\mf A}^*}$;
or $\mi{reduced}^-((\varepsilon_1^*)^{\frac{1}{r^*}}\gle ((\varepsilon_2^*)^{\frac{1}{r^*}}\mult (b^*)^{q_b^*}))\gle
    \mi{reduced}^+((\varepsilon_1^*)^{\frac{1}{r^*}}\gle ((\varepsilon_2^*)^{\frac{1}{r^*}}\mult (b^*)^{q_b^*}))\in \mbb{S}$; 
$\mi{reduced}^-((\varepsilon_1^*)^{\frac{1}{r^*}}\gle ((\varepsilon_2^*)^{\frac{1}{r^*}}\mult (b^*)^{q_b^*}))\gle
 \mi{reduced}^+((\varepsilon_1^*)^{\frac{1}{r^*}}\gle ((\varepsilon_2^*)^{\frac{1}{r^*}}\mult (b^*)^{q_b^*}))\in \mbb{S}$;
$\mi{reduced}^-((\varepsilon_1^*)^{\frac{1}{r^*}}\gle ((\varepsilon_2^*)^{\frac{1}{r^*}}\mult (b^*)^{q_b^*}))\gle
 \mi{reduced}^+((\varepsilon_1^*)^{\frac{1}{r^*}}\gle ((\varepsilon_2^*)^{\frac{1}{r^*}}\mult (b^*)^{q_b^*}))\in \mbb{S}$,  
$\mi{atoms}(\mi{reduced}^-((\varepsilon_1^*)^{\frac{1}{r^*}}\gle ((\varepsilon_2^*)^{\frac{1}{r^*}}\mult (b^*)^{q_b^*})))\cup 
 \mi{qatoms}(\mi{reduced}^-((\varepsilon_1^*)^{\frac{1}{r^*}}\gle ((\varepsilon_2^*)^{\frac{1}{r^*}}\mult (b^*)^{q_b^*})))\underset{\text{(\ref{eq7a})}}{\subseteq}
 \mi{atoms}((\varepsilon_1^*)^{\frac{1}{r^*}})\cup \mi{qatoms}((\varepsilon_1^*)^{\frac{1}{r^*}})=\mi{atoms}(\varepsilon_1^*)\cup \mi{qatoms}(\varepsilon_1^*)\subseteq \mi{dom}({\mc V}_{\alpha-1})$,
$\mi{atoms}(b^*)\cup \mi{qatoms}(b^*)\subseteq \mi{atoms}(\upsilon^*)\cup \mi{qatoms}(\upsilon^*)\subseteq \mi{dom}({\mc V}_{\alpha-1})$,
$\mi{atoms}(\mi{reduced}^+((\varepsilon_1^*)^{\frac{1}{r^*}}\gle ((\varepsilon_2^*)^{\frac{1}{r^*}}\mult (b^*)^{q_b^*})))\cup 
 \mi{qatoms}(\mi{reduced}^+((\varepsilon_1^*)^{\frac{1}{r^*}}\gle ((\varepsilon_2^*)^{\frac{1}{r^*}}\mult (b^*)^{q_b^*})))\underset{\text{(\ref{eq7b})}}{\subseteq}
 \mi{atoms}((\varepsilon_2^*)^{\frac{1}{r^*}}\mult (b^*)^{q_b^*})\cup \mi{qatoms}((\varepsilon_2^*)^{\frac{1}{r^*}}\mult (b^*)^{q_b^*})=
 \mi{atoms}(\varepsilon_2^*)\cup \mi{qatoms}(\varepsilon_2^*)\cup \mi{atoms}(b^*)\cup \mi{qatoms}(b^*)\subseteq 
 \mi{atoms}(\varepsilon_2^*)\cup \mi{qatoms}(\varepsilon_2^*)\cup \mi{atoms}(\upsilon^*)\cup \mi{qatoms}(\upsilon^*)\subseteq \mi{dom}({\mc V}_{\alpha-1})$,
${\mc A}^\gu=\mi{atoms}(\mbb{S})\cup \{\gu\}\cup (\mi{tcons}(\mbb{S})\cap \overline{C}_{\mc L})\cup \mi{qatoms}(\mbb{S})\subseteq
             \mi{GAtom}_{{\mc L}\cup \tilde{\mbb{W}}^*}\cup \{\gu\}\cup \overline{C}_{\mc L}\cup \mi{GQAtom}_{{\mc L}\cup \tilde{\mbb{W}}^*}$,
$\mi{reduced}^-((\varepsilon_1^*)^{\frac{1}{r^*}}\gle ((\varepsilon_2^*)^{\frac{1}{r^*}}\mult (b^*)^{q_b^*}))\gle
 \mi{reduced}^+((\varepsilon_1^*)^{\frac{1}{r^*}}\gle ((\varepsilon_2^*)^{\frac{1}{r^*}}\mult (b^*)^{q_b^*}))\in \mi{GOrdLit}_{{\mc A}^\gu}^{{\mc L}\cup \tilde{\mbb{W}}^*}\subseteq
                                                                                                                 \mi{GOrdLit}_{\mi{GAtom}_{{\mc L}\cup \tilde{\mbb{W}}^*}\cup \{\gu\}\cup \overline{C}_{\mc L}\cup \mi{GQAtom}_{{\mc L}\cup \tilde{\mbb{W}}^*}}^{{\mc L}\cup \tilde{\mbb{W}}^*}$,
$\mi{reduced}^-((\varepsilon_1^*)^{\frac{1}{r^*}}\gle ((\varepsilon_2^*)^{\frac{1}{r^*}}\mult (b^*)^{q_b^*}))\not\sqsubseteq 
 \mi{reduced}^+((\varepsilon_1^*)^{\frac{1}{r^*}}\gle ((\varepsilon_2^*)^{\frac{1}{r^*}}\mult (b^*)^{q_b^*}))$;
$\mi{reduced}^-((\varepsilon_1^*)^{\frac{1}{r^*}}\gle ((\varepsilon_2^*)^{\frac{1}{r^*}}\mult (b^*)^{q_b^*}))\gle
 \mi{reduced}^+((\varepsilon_1^*)^{\frac{1}{r^*}}\gle ((\varepsilon_2^*)^{\frac{1}{r^*}}\mult (b^*)^{q_b^*}))$ is not a contradiction or a tautology;
$\{\gz\gle a \,|\, a\in \mi{atoms}(\upsilon^*)\cup \mi{qatoms}(\upsilon^*)\}\subseteq \mbb{S}$,
$\{\gz\gle a \,|\, a\in \mi{atoms}(\mi{reduced}^-((\varepsilon_1^*)^{\frac{1}{r^*}}\gle ((\varepsilon_2^*)^{\frac{1}{r^*}}\mult (b^*)^{q_b^*})))\cup 
                        \mi{qatoms}(\mi{reduced}^-((\varepsilon_1^*)^{\frac{1}{r^*}}\gle ((\varepsilon_2^*)^{\frac{1}{r^*}}\mult (b^*)^{q_b^*})))\cup
                        \mi{atoms}(\mi{reduced}^+((\varepsilon_1^*)^{\frac{1}{r^*}}\gle ((\varepsilon_2^*)^{\frac{1}{r^*}}\mult (b^*)^{q_b^*})))\cup 
                        \mi{qatoms}(\mi{reduced}^+((\varepsilon_1^*)^{\frac{1}{r^*}}\gle ((\varepsilon_2^*)^{\frac{1}{r^*}}\mult (b^*)^{q_b^*})))\}\subseteq
 \{\gz\gle a \,|\, a\in \mi{atoms}(\varepsilon_1^*)\cup \mi{qatoms}(\varepsilon_1^*)\cup \mi{atoms}(\varepsilon_2^*)\cup \mi{qatoms}(\varepsilon_2^*)\cup \mi{atoms}(\upsilon^*)\cup \mi{qatoms}(\upsilon^*)\}\subseteq \mbb{S}$;
$\{\mi{reduced}^-((\varepsilon_1^*)^{\frac{1}{r^*}}\gle ((\varepsilon_2^*)^{\frac{1}{r^*}}\mult (b^*)^{q_b^*}))\gle
   \mi{reduced}^+((\varepsilon_1^*)^{\frac{1}{r^*}}\gle ((\varepsilon_2^*)^{\frac{1}{r^*}}\mult (b^*)^{q_b^*}))\}\subseteq \mbb{S}$ is guarded with respect to $\mbb{S}$;
$\mi{reduced}^-((\varepsilon_1^*)^{\frac{1}{r^*}}\gle ((\varepsilon_2^*)^{\frac{1}{r^*}}\mult (b^*)^{q_b^*}))\gle
 \mi{reduced}^+((\varepsilon_1^*)^{\frac{1}{r^*}}\gle ((\varepsilon_2^*)^{\frac{1}{r^*}}\mult (b^*)^{q_b^*}))\in \langle \mbb{S}\rangle$,
$\mi{reduced}^-((\varepsilon_1^*)^{\frac{1}{r^*}}\gle ((\varepsilon_2^*)^{\frac{1}{r^*}}\mult (b^*)^{q_b^*}))\gle
 \mi{reduced}^+((\varepsilon_1^*)^{\frac{1}{r^*}}\gle ((\varepsilon_2^*)^{\frac{1}{r^*}}\mult (b^*)^{q_b^*}))=
 \mi{reduced}((\varepsilon_1^*)^{\frac{1}{r^*}}\gle ((\varepsilon_2^*)^{\frac{1}{r^*}}\mult (b^*)^{q_b^*}))\in \mi{clo}$;
by (\ref{eq8f}e) for $\alpha-1<\xi\leq \omega$,
$\|\mi{reduced}^-((\varepsilon_1^*)^{\frac{1}{r^*}}\gle ((\varepsilon_2^*)^{\frac{1}{r^*}}\mult (b^*)^{q_b^*}))\|^{{\mc V}_{\alpha-1}}<
 \|\mi{reduced}^+((\varepsilon_1^*)^{\frac{1}{r^*}}\gle ((\varepsilon_2^*)^{\frac{1}{r^*}}\mult (b^*)^{q_b^*}))\|^{{\mc V}_{\alpha-1}}$;
$\|(\varepsilon_1^*)^{\frac{1}{r^*}}\|^{{\mc V}_{\alpha-1}}=\left(\|\varepsilon_1^*\|^{{\mc V}_{\alpha-1}}\right)^{\frac{1}{r^*}}\in (0,1)$,
$\|(\varepsilon_1^*)^{\frac{1}{r^*}}\|^{{\mc V}_{\alpha-1}}=\left(\|\varepsilon_1^*\|^{{\mc V}_{\alpha-1}}\right)^{\frac{1}{r^*}}\underset{\text{(\ref{eq7iiii})}}{<}
 \|(\varepsilon_2^*)^{\frac{1}{r^*}}\mult (b^*)^{q_b^*}\|^{{\mc V}_{\alpha-1}}=\left(\|\varepsilon_2^*\|^{{\mc V}_{\alpha-1}}\right)^{\frac{1}{r^*}}\fswedge {\mc V}_{\alpha-1}(b^*)^{q_b^*}$,
$\left(\frac{\|\varepsilon_1^*\|^{{\mc V}_{\alpha-1}}}
            {\|\varepsilon_2^*\|^{{\mc V}_{\alpha-1}}}\right)^{\frac{1}{r^*}}=
 \frac{\left(\|\varepsilon_1^*\|^{{\mc V}_{\alpha-1}}\right)^{\frac{1}{r^*}}}
      {\left(\|\varepsilon_2^*\|^{{\mc V}_{\alpha-1}}\right)^{\frac{1}{r^*}}}<{\mc V}_{\alpha-1}(b^*)^{q_b^*}$,
which is a contradiction with ${\mc V}_{\alpha-1}(b^*)^{q_b^*}\leq \left(\frac{\|\varepsilon_1^*\|^{{\mc V}_{\alpha-1}}}
                                                                              {\|\varepsilon_2^*\|^{{\mc V}_{\alpha-1}}}\right)^{\frac{1}{r^*}}$.

Case 5.1.2:
$\bigfwedge \mbb{U}_{\alpha-1}\leq \bigfwedge \mbb{UE}_{\alpha-1}$.
Then ${\mf A}^*\models \mbb{S}$,
$\mi{atoms}(\varepsilon_1^*)\cup \mi{qatoms}(\varepsilon_1^*), \mi{atoms}(\varepsilon_2^*)\cup \mi{qatoms}(\varepsilon_2^*)\subseteq \mi{dom}({\mc V}_{\alpha-1})$,
$\|\varepsilon_2^*\|^{{\mc V}_{\alpha-1}}, \|\varepsilon_2^*\|^{{\mf A}^*}\in (0,1]$,
$\bigfwedge \mbb{U}_{\alpha-1}=\mi{min}(\bigfwedge \mbb{UE}_{\alpha-1},\bigfwedge \mbb{U}_{\alpha-1})=\left(\frac{\|\varepsilon_1^*\|^{{\mc V}_{\alpha-1}}}
                                                                                                                 {\|\varepsilon_2^*\|^{{\mc V}_{\alpha-1}}}\right)^{\frac{1}{r^*}}\in [0,1)$,
$\bigfwedge \emptyset=1$,
$\mbb{U}_{\alpha-1}\neq \emptyset$;
there exists $\delta(\alpha-1)^{u^*}\gle \upsilon^*\in \mi{clo}$, 
$u^*\in \mbb{Q}^+$,
$\upsilon^*\in \{\gu\}\cup \mi{GConj}_{\mc A}^{{\mc L}\cup \tilde{\mbb{W}}^*}$,
$\mi{atoms}(\upsilon^*)\cup \mi{qatoms}(\upsilon^*)\subseteq \mi{dom}({\mc V}_{\alpha-1})$, satisfying
${\mc V}_{\alpha-1}(\gu)=1>\left(\|\upsilon^*\|^{{\mc V}_{\alpha-1}}\right)^{\frac{1}{u^*}}\in \mbb{U}_{\alpha-1}\underset{\text{(\ref{eq8jj}a)}}{\subseteq} (0,1]$;
$\|\upsilon^*\|^{{\mc V}_{\alpha-1}}=\left(\|\upsilon^*\|^{{\mc V}_{\alpha-1}}\right)^{\frac{u^*}{u^*}}\in (0,1)$,
$\|\upsilon^*\|^{{\mc V}_{\alpha-1}}<{\mc V}_{\alpha-1}(\gu)=1$,
$\upsilon^*\neq \gu$,
$\upsilon^*\in \mi{GConj}_{{\mc A}^\gu}^{{\mc L}\cup \tilde{\mbb{W}}^*}=\mi{GConj}_{\mc A}^{{\mc L}\cup \tilde{\mbb{W}}^*}$;
there exist $\{l_0^*,\dots,l_{n^*}^*\}\subseteq \mbb{S}$ being guarded with respect to $\mbb{S}$,
$\langle l_0^*\rangle,\dots,\langle l_{n^*}^*\rangle\in \langle \mbb{S}\rangle$, $u_0^*,\dots,u_{n^*}^*\in \mbb{Q}^+$ satisfying 
$\delta(\alpha-1)^{u^*}\gle \upsilon^*=\mi{reduced}(\bigmult_{i=0}^{n^*} \langle l_i^*\rangle^{u_i^*})\in \mi{clo}$;
$\mi{atoms}(\upsilon^*)\cup \mi{qatoms}(\upsilon^*)\subseteq 
 \mi{atoms}(\mi{reduced}(\bigmult_{i=0}^{n^*} \langle l_i^*\rangle^{u_i^*}))\cup \mi{qatoms}(\mi{reduced}(\bigmult_{i=0}^{n^*} \langle l_i^*\rangle^{u_i^*}))\underset{\text{(\ref{eq7g})}}{\subseteq}
 \mi{atoms}(\bigmult_{i=0}^{n^*} \langle l_i^*\rangle^{u_i^*})\cup \mi{qatoms}(\bigmult_{i=0}^{n^*} \langle l_i^*\rangle^{u_i^*})=
 \mi{atoms}(l_0^*,\dots,l_{n^*}^*)\cup \mi{qatoms}(l_0^*,\dots,l_{n^*}^*)$,
$\{\gz\gle a \,|\, a\in \mi{atoms}(\upsilon^*)\cup \mi{qatoms}(\upsilon^*)\}\subseteq \{\gz\gle a \,|\, a\in \mi{atoms}(l_0^*,\dots,l_{n^*}^*)\cup \mi{qatoms}(l_0^*,\dots,l_{n^*}^*)\}\subseteq \mbb{S}$,
$\mi{atoms}(\upsilon^*)\cup \mi{tcons}(\upsilon^*)\cup \mi{qatoms}(\upsilon^*)\subseteq {\mc A}^\gu=\mi{atoms}(\mbb{S})\cup \{\gu\}\cup (\mi{tcons}(\mbb{S})\cap \overline{C}_{\mc L})\cup \mi{qatoms}(\mbb{S})$,
$\mi{tcons}(\upsilon^*)\subseteq \mi{tcons}(\mbb{S})\cap \overline{C}_{\mc L}\subseteq \mi{dom}({\mc V}_{\alpha-1})$, 
$\mi{atoms}(\upsilon^*)\cup \mi{tcons}(\upsilon^*)\cup \mi{qatoms}(\upsilon^*)\subseteq \mi{atoms}(\mbb{S})\cup (\mi{tcons}(\mbb{S})\cap \overline{C}_{\mc L})\cup \mi{qatoms}(\mbb{S})$;
for all $c\in \mi{tcons}(\upsilon^*)\subseteq \mi{tcons}(\mbb{S})\cap \overline{C}_{\mc L}$,
$\|c\|^{{\mf A}^*}=\underline{c}\in C_{\mc L}\subseteq (0,1)$;
for all $a\in \mi{atoms}(\upsilon^*)\cup \mi{qatoms}(\upsilon^*)$,
${\mf A}^*\models \gz\gle a\in \mbb{S}$,
$\|\gz\gle a\|^{{\mf A}^*}=\|\gz\|^{{\mf A}^*}\fle \|a\|^{{\mf A}^*}=1$,
$\|\gz\|^{{\mf A}^*}=0<\|a\|^{{\mf A}^*}\in (0,1]$;
$\|\upsilon^*\|^{{\mf A}^*}\in (0,1]$,
$(\mi{atoms}(\upsilon^*)\cup \mi{tcons}(\upsilon^*)\cup \mi{qatoms}(\upsilon^*))\cap (\mi{atoms}(\gu)\cup \mi{tcons}(\gu)\cup \mi{qatoms}(\gu))=
 (\mi{atoms}(\upsilon^*)\cup \overline{C}_{\mc L}\cup \mi{qatoms}(\upsilon^*))\cap \{\gu\}=\emptyset$,
$\gu\not\in \mi{GConj}_{\mi{tcons}(S)\cap \overline{C}_{\mc L}}^{\mc L}$;
by (\ref{eq8l}b) for $\gu$ and $\upsilon^*$, either $\gu\gleq \upsilon^*\in \mbb{S}$ or $\upsilon^*\gle \gu\in \mbb{S}$;
either $\gu\gleq \upsilon^*\in \mbb{S}$,
${\mc A}^\gu=\mi{atoms}(\mbb{S})\cup \{\gu\}\cup (\mi{tcons}(\mbb{S})\cap \overline{C}_{\mc L})\cup \mi{qatoms}(\mbb{S})\subseteq
             \mi{GAtom}_{{\mc L}\cup \tilde{\mbb{W}}^*}\cup \{\gu\}\cup \overline{C}_{\mc L}\cup \mi{GQAtom}_{{\mc L}\cup \tilde{\mbb{W}}^*}$,
$\gu\gleq \upsilon^*\in \mi{GOrdLit}_{{\mc A}^\gu}^{{\mc L}\cup \tilde{\mbb{W}}^*}\subseteq
                        \mi{GOrdLit}_{\mi{GAtom}_{{\mc L}\cup \tilde{\mbb{W}}^*}\cup \{\gu\}\cup \overline{C}_{\mc L}\cup \mi{GQAtom}_{{\mc L}\cup \tilde{\mbb{W}}^*}}^{{\mc L}\cup \tilde{\mbb{W}}^*}$,
$\upsilon^*\neq \gz$,
$\upsilon^*\not\sqsubseteq \gu$;
$\gu\gleq \upsilon^*$ is not a contradiction or a tautology;
$\{\gu\gleq \upsilon^*\}\subseteq \mbb{S}$ is guarded with respect to $\mbb{S}$;
$\gu\gleq \upsilon^*\in \langle \mbb{S}\rangle$,
$\gu\gleq \upsilon^*=\mi{reduced}(\gu\gleq \upsilon^*)\in \mi{clo}$;
by (\ref{eq8f}d) for $\alpha-1<\xi\leq \omega$, ${\mc V}_{\alpha-1}(\gu)=1\leq \|\upsilon^*\|^{{\mc V}_{\alpha-1}}$, which is a contradiction with $\|\upsilon^*\|^{{\mc V}_{\alpha-1}}\in (0,1)$;
or $\upsilon^*\gle \gu\in \mbb{S}$;
${\mf A}^*\models \upsilon^*\gle \gu\in \mbb{S}$,
$\|\upsilon^*\gle \gu\|^{{\mf A}^*}=\|\upsilon^*\|^{{\mf A}^*}\fle \|\gu\|^{{\mf A}^*}=1$,
$\|\upsilon^*\|^{{\mf A}^*}<\|\gu\|^{{\mf A}^*}=1$,
$\|\upsilon^*\|^{{\mf A}^*}\in (0,1)$;
there exists $b^*\in \mi{atoms}(\upsilon^*)\cup \mi{tcons}(\upsilon^*)\cup \mi{qatoms}(\upsilon^*)\subseteq 
                     \mi{dom}({\mc V}_{\alpha-1})\cap (\mi{atoms}(\mbb{S})\cup (\mi{tcons}(\mbb{S})\cap \overline{C}_{\mc L})\cup \mi{qatoms}(\mbb{S}))$ satisfying $\|b^*\|^{{\mf A}^*}\in (0,1)$.
We get two cases for $\left(\frac{\|\varepsilon_1^*\|^{{\mf A}^*}}
                                 {\|\varepsilon_2^*\|^{{\mf A}^*}}\right)^{\frac{1}{r^*}}\in [0,1)$.

Case 5.1.2.1:
$\left(\frac{\|\varepsilon_1^*\|^{{\mf A}^*}}
            {\|\varepsilon_2^*\|^{{\mf A}^*}}\right)^{\frac{1}{r^*}}=0$.
This case is the same as Case 5.1.1.1.

Case 5.1.2.2:
$\left(\frac{\|\varepsilon_1^*\|^{{\mf A}^*}}
            {\|\varepsilon_2^*\|^{{\mf A}^*}}\right)^{\frac{1}{r^*}}\in (0,1)$.
This case is the same as Case 5.1.1.2.

Case 5.2:
There exists $(\varepsilon_1^*\mult \delta(\alpha-1)^{r^*})\gle \varepsilon_2^*\in \mi{clo}$, 
$\varepsilon_i^*\in \{\gu\}\cup \mi{GConj}_{{\mc A}^\gu}^{{\mc L}\cup \tilde{\mbb{W}}^*}=\{\gu\}\cup \mi{GConj}_{\mc A}^{{\mc L}\cup \tilde{\mbb{W}}^*}$, 
$\mi{atoms}(\varepsilon_i^*)\cup \mi{qatoms}(\varepsilon_i^*)\subseteq \mi{dom}({\mc V}_{\alpha-1})$, 
$0<\|\varepsilon_2^*\|^{{\mc V}_{\alpha-1}}\leq \|\varepsilon_1^*\|^{{\mc V}_{\alpha-1}}$,
$r^*\in \mbb{Q}^+$, such that
$\mi{max}(\bigfvee \mbb{DE}_{\alpha-1},\bigfvee \mbb{D}_{\alpha-1})=\bigfwedge \mbb{U}_{\alpha-1}=\left(\frac{\|\varepsilon_2^*\|^{{\mc V}_{\alpha-1}}}
                                                                                                             {\|\varepsilon_1^*\|^{{\mc V}_{\alpha-1}}}\right)^{\frac{1}{r^*}}$.
Then ${\mf A}^*\models \mbb{S}$,
${\mf A}^*\models \mi{clo}$,
$\|\varepsilon_1^*\|^{{\mc V}_{\alpha-1}}, \|\varepsilon_2^*\|^{{\mc V}_{\alpha-1}},
 \left(\frac{\|\varepsilon_2^*\|^{{\mc V}_{\alpha-1}}}
            {\|\varepsilon_1^*\|^{{\mc V}_{\alpha-1}}}\right)^{\frac{1}{r^*}}\in (0,1]$,
${\mf A}^*\models (\varepsilon_1^*\mult \delta(\alpha-1)^{r^*})\gle \varepsilon_2^*\in \mi{clo}$,
$\|(\varepsilon_1^*\mult \delta(\alpha-1)^{r^*})\gle \varepsilon_2^*\|^{{\mf A}^*}=
 \|\varepsilon_1^*\|^{{\mf A}^*}\fswedge \left(\|\delta(\alpha-1)\|^{{\mf A}^*}\right)^{r^*}\fle \|\varepsilon_2^*\|^{{\mf A}^*}=1$,
$\|\varepsilon_1^*\|^{{\mf A}^*}\fswedge \left(\|\delta(\alpha-1)\|^{{\mf A}^*}\right)^{r^*}<\|\varepsilon_2^*\|^{{\mf A}^*}\in (0,1]$;
there exist $\{k_0^*,\dots,k_{m^*}^*\}\subseteq \mbb{S}$ being guarded with respect to $\mbb{S}$,
$\langle k_0^*\rangle,\dots,\langle k_{m^*}^*\rangle\in \langle \mbb{S}\rangle$, $r_0^*,\dots,r_{m^*}^*\in \mbb{Q}^+$ satisfying 
$(\varepsilon_1^*\mult \delta(\alpha-1)^{r^*})\gle \varepsilon_2^*=\mi{reduced}(\bigmult_{i=0}^{m^*} \langle k_i^*\rangle^{r_i^*})\in \mi{clo}$;
$\delta(\alpha-1)\in \mi{atoms}(\mbb{S})\cup \mi{qatoms}(\mbb{S})$,
$\mi{atoms}(\varepsilon_1^*)\cup \mi{qatoms}(\varepsilon_1^*)\cup \mi{atoms}(\delta(\alpha-1))\cup \mi{qatoms}(\delta(\alpha-1))\cup \mi{atoms}(\varepsilon_2^*)\cup \mi{qatoms}(\varepsilon_2^*)\subseteq 
 \mi{atoms}(\mi{reduced}(\bigmult_{i=0}^{m^*} \langle k_i^*\rangle^{r_i^*}))\cup \mi{qatoms}(\mi{reduced}(\bigmult_{i=0}^{m^*} \langle k_i^*\rangle^{r_i^*}))\underset{\text{(\ref{eq7g})}}{\subseteq}
 \mi{atoms}(\bigmult_{i=0}^{m^*} \langle k_i^*\rangle^{r_i^*})\cup \mi{qatoms}(\bigmult_{i=0}^{m^*} \langle k_i^*\rangle^{r_i^*})=
 \mi{atoms}(k_0^*,\dots,k_{m^*}^*)\cup \mi{qatoms}(k_0^*,\dots,k_{m^*}^*)$,
$\{\gz\gle a \,|\, a\in \mi{atoms}(\varepsilon_1^*)\cup \mi{qatoms}(\varepsilon_1^*)\cup \mi{atoms}(\delta(\alpha-1))\cup \mi{qatoms}(\delta(\alpha-1))\cup \mi{atoms}(\varepsilon_2^*)\cup \mi{qatoms}(\varepsilon_2^*)\}\subseteq 
 \{\gz\gle a \,|\, a\in \mi{atoms}(k_0^*,\dots,k_{m^*}^*)\cup \mi{qatoms}(k_0^*,\dots,k_{m^*}^*)\}\subseteq \mbb{S}$,
${\mf A}^*\models \gz\gle \delta(\alpha-1)\in \mbb{S}$,
$\|\gz\gle \delta(\alpha-1)\|^{{\mf A}^*}=\|\gz\|^{{\mf A}^*}\fle \|\delta(\alpha-1)\|^{{\mf A}^*}=1$,
$\|\gz\|^{{\mf A}^*}=0<\|\delta(\alpha-1)\|^{{\mf A}^*}\in (0,1]$,
$\mi{atoms}(\varepsilon_1^*)\cup \mi{tcons}(\varepsilon_1^*)\cup \mi{qatoms}(\varepsilon_1^*)\subseteq {\mc A}^\gu=\mi{atoms}(\mbb{S})\cup \{\gu\}\cup (\mi{tcons}(\mbb{S})\cap \overline{C}_{\mc L})\cup \mi{qatoms}(\mbb{S})$;
for all $c\in \mi{tcons}(\varepsilon_1^*)\subseteq \{\gu\}\cup \overline{C}_{\mc L}$,
either $c=\gu$, $\|c\|^{{\mf A}^*}=\|\gu\|^{{\mf A}^*}=1$,
or $c\in \overline{C}_{\mc L}$, $\|c\|^{{\mf A}^*}=\underline{c}\in C_{\mc L}\subseteq (0,1)$;
$\|c\|^{{\mf A}^*}\in (0,1]$;
for all $a\in \mi{atoms}(\varepsilon_1^*)\cup \mi{qatoms}(\varepsilon_1^*)$,  
${\mf A}^*\models \gz\gle a\in \mbb{S}$,
$\|\gz\gle a\|^{{\mf A}^*}=\|\gz\|^{{\mf A}^*}\fle \|a\|^{{\mf A}^*}=1$,
$\|\gz\|^{{\mf A}^*}=0<\|a\|^{{\mf A}^*}\in (0,1]$;
$\|\varepsilon_1^*\|^{{\mf A}^*}\in (0,1]$,
$((\varepsilon_1^*\mult \delta(\alpha-1)^{r^*})\gle \varepsilon_2^*)^{\frac{1}{r^*}}=((\varepsilon_1^*)^{\frac{1}{r^*}}\mult \delta(\alpha-1)^{\frac{r^*}{r^*}})\gle (\varepsilon_2^*)^{\frac{1}{r^*}}=
 ((\varepsilon_1^*)^{\frac{1}{r^*}}\mult \delta(\alpha-1))\gle (\varepsilon_2^*)^{\frac{1}{r^*}}\underset{\text{(\ref{eq8d})}}{\in} \mi{clo}$.
We get two cases for $\bigfvee \mbb{DE}_{\alpha-1}$ and $\bigfvee \mbb{D}_{\alpha-1}$.

Case 5.2.1:
$\bigfvee \mbb{DE}_{\alpha-1}>\bigfvee \mbb{D}_{\alpha-1}$.
Then ${\mf A}^*\models \mbb{S}$,
${\mf A}^*\models \mi{clo}$,
$\mi{atoms}(\varepsilon_1^*)\cup \mi{qatoms}(\varepsilon_1^*), \mi{atoms}(\varepsilon_2^*)\cup \mi{qatoms}(\varepsilon_2^*)\subseteq \mi{dom}({\mc V}_{\alpha-1})$,
$\|\varepsilon_1^*\|^{{\mc V}_{\alpha-1}}, \|\varepsilon_1^*\|^{{\mf A}^*}, \left(\|\varepsilon_1^*\|^{{\mf A}^*}\right)^{\frac{1}{r^*}}, 
 \|\varepsilon_2^*\|^{{\mf A}^*}, \left(\|\varepsilon_2^*\|^{{\mf A}^*}\right)^{\frac{1}{r^*}}\in (0,1]$,
$\bigfvee \mbb{DE}_{\alpha-1}=\mi{max}(\bigfvee \mbb{DE}_{\alpha-1},\bigfvee \mbb{D}_{\alpha-1})=\left(\frac{\|\varepsilon_2^*\|^{{\mc V}_{\alpha-1}}}
                                                                                                            {\|\varepsilon_1^*\|^{{\mc V}_{\alpha-1}}}\right)^{\frac{1}{r^*}}\in (0,1]$,
$\bigfvee \emptyset=0$,
$\mbb{DE}_{\alpha-1}\neq \emptyset$;
there exists $\upsilon^*\gleq \delta(\alpha-1)^{u^*}\in \mi{clo}$, 
$\upsilon^*\in \{\gu\}\cup \mi{GConj}_{{\mc A}^\gu}^{{\mc L}\cup \tilde{\mbb{W}}^*}=\{\gu\}\cup \mi{GConj}_{\mc A}^{{\mc L}\cup \tilde{\mbb{W}}^*}$,
$\mi{atoms}(\upsilon^*)\cup \mi{qatoms}(\upsilon^*)\subseteq \mi{dom}({\mc V}_{\alpha-1})$, 
$u^*\in \mbb{Q}^+$, satisfying
$\left(\|\upsilon^*\|^{{\mc V}_{\alpha-1}}\right)^{\frac{1}{u^*}}\in \mbb{DE}_{\alpha-1}\underset{\text{(\ref{eq8jj}a)}}{\subseteq} (0,1]$;
$\|\upsilon^*\|^{{\mc V}_{\alpha-1}}=\left(\|\upsilon^*\|^{{\mc V}_{\alpha-1}}\right)^{\frac{u^*}{u^*}}\in (0,1]$;
there exist $\{l_0^*,\dots,l_{n^*}^*\}\subseteq \mbb{S}$ being guarded with respect to $\mbb{S}$,
$\langle l_0^*\rangle,\dots,\langle l_{n^*}^*\rangle\in \langle \mbb{S}\rangle$, $u_0^*,\dots,u_{n^*}^*\in \mbb{Q}^+$ satisfying 
$\upsilon^*\gleq \delta(\alpha-1)^{u^*}=\mi{reduced}(\bigmult_{i=0}^{n^*} \langle l_i^*\rangle^{u_i^*})\in \mi{clo}$;
$\mi{atoms}(\upsilon^*)\cup \mi{qatoms}(\upsilon^*)\subseteq 
 \mi{atoms}(\mi{reduced}(\bigmult_{i=0}^{n^*} \langle l_i^*\rangle^{u_i^*}))\cup \mi{qatoms}(\mi{reduced}(\bigmult_{i=0}^{n^*} \langle l_i^*\rangle^{u_i^*}))\underset{\text{(\ref{eq7g})}}{\subseteq}
 \mi{atoms}(\bigmult_{i=0}^{n^*} \langle l_i^*\rangle^{u_i^*})\cup \mi{qatoms}(\bigmult_{i=0}^{n^*} \langle l_i^*\rangle^{u_i^*})=
 \mi{atoms}(l_0^*,\dots,l_{n^*}^*)\cup \mi{qatoms}(l_0^*,\dots,l_{n^*}^*)$,
$\{\gz\gle a \,|\, a\in \mi{atoms}(\upsilon^*)\cup \mi{qatoms}(\upsilon^*)\}\subseteq \{\gz\gle a \,|\, a\in \mi{atoms}(l_0^*,\dots,l_{n^*}^*)\cup \mi{qatoms}(l_0^*,\dots,l_{n^*}^*)\}\subseteq \mbb{S}$,
$\mi{atoms}(\upsilon^*)\cup \mi{tcons}(\upsilon^*)\cup \mi{qatoms}(\upsilon^*)\subseteq {\mc A}^\gu=\mi{atoms}(\mbb{S})\cup \{\gu\}\cup (\mi{tcons}(\mbb{S})\cap \overline{C}_{\mc L})\cup \mi{qatoms}(\mbb{S})$;
for all $c\in \mi{tcons}(\upsilon^*)\subseteq \{\gu\}\cup (\mi{tcons}(\mbb{S})\cap \overline{C}_{\mc L})$,
either $c=\gu$, $\|c\|^{{\mf A}^*}=\|\gu\|^{{\mf A}^*}=1$,
or $c\in \mi{tcons}(\mbb{S})\cap \overline{C}_{\mc L}$, $\|c\|^{{\mf A}^*}=\underline{c}\in C_{\mc L}\subseteq (0,1)$;
$\|c\|^{{\mf A}^*}\in (0,1]$;
for all $a\in \mi{atoms}(\upsilon^*)\cup \mi{qatoms}(\upsilon^*)$,
${\mf A}^*\models \gz\gle a\in \mbb{S}$,
$\|\gz\gle a\|^{{\mf A}^*}=\|\gz\|^{{\mf A}^*}\fle \|a\|^{{\mf A}^*}=1$,
$\|\gz\|^{{\mf A}^*}=0<\|a\|^{{\mf A}^*}\in (0,1]$;
$\|\upsilon^*\|^{{\mf A}^*}\in (0,1]$,
$((\varepsilon_1^*)^{\frac{1}{r^*}}\mult \delta(\alpha-1))\gle (\varepsilon_2^*)^{\frac{1}{r^*}}\in \mi{clo}$,
$(\upsilon^*\gleq \delta(\alpha-1)^{u^*})^{\frac{1}{u^*}}=(\upsilon^*)^{\frac{1}{u^*}}\gleq \delta(\alpha-1)^{\frac{u^*}{u^*}}=(\upsilon^*)^{\frac{1}{u^*}}\gleq \delta(\alpha-1)\underset{\text{(\ref{eq8d})}}{\in} \mi{clo}$,
$\delta(\alpha-1)\in \mi{atoms}(\mbb{S})\cup \mi{qatoms}(\mbb{S})$,
$\delta(\alpha-1)\in \mi{GConj}_{{\mc A}^\gu}^{{\mc L}\cup \tilde{\mbb{W}}^*}$,
\begin{alignat*}{1}
& \mi{reduced}((((\varepsilon_1^*)^{\frac{1}{r^*}}\mult \delta(\alpha-1))\gle (\varepsilon_2^*)^{\frac{1}{r^*}})\mult ((\upsilon^*)^{\frac{1}{u^*}}\gleq \delta(\alpha-1)))= \\
& \mi{reduced}(((\varepsilon_1^*)^{\frac{1}{r^*}}\mult (\upsilon^*)^{\frac{1}{u^*}}\mult \delta(\alpha-1))\gle ((\varepsilon_2^*)^{\frac{1}{r^*}}\mult \delta(\alpha-1)))\overset{\text{(\ref{eq7h})}}{=\!\!=} \\
& \mi{reduced}(((\varepsilon_1^*)^{\frac{1}{r^*}}\mult (\upsilon^*)^{\frac{1}{u^*}})\gle (\varepsilon_2^*)^{\frac{1}{r^*}})= \\
& \mi{reduced}^-(((\varepsilon_1^*)^{\frac{1}{r^*}}\mult (\upsilon^*)^{\frac{1}{u^*}})\gle (\varepsilon_2^*)^{\frac{1}{r^*}})\gle
  \mi{reduced}^+(((\varepsilon_1^*)^{\frac{1}{r^*}}\mult (\upsilon^*)^{\frac{1}{u^*}})\gle (\varepsilon_2^*)^{\frac{1}{r^*}})\underset{\text{(\ref{eq8c})}}{\in} \mi{clo},
\end{alignat*}
${\mf A}^*\models \mi{reduced}^-(((\varepsilon_1^*)^{\frac{1}{r^*}}\mult (\upsilon^*)^{\frac{1}{u^*}})\gle (\varepsilon_2^*)^{\frac{1}{r^*}})\gle
                  \mi{reduced}^+(((\varepsilon_1^*)^{\frac{1}{r^*}}\mult (\upsilon^*)^{\frac{1}{u^*}})\gle (\varepsilon_2^*)^{\frac{1}{r^*}})\in \mi{clo}$,
$\|\mi{reduced}^-(((\varepsilon_1^*)^{\frac{1}{r^*}}\mult (\upsilon^*)^{\frac{1}{u^*}})\gle (\varepsilon_2^*)^{\frac{1}{r^*}})\gle
   \mi{reduced}^+(((\varepsilon_1^*)^{\frac{1}{r^*}}\mult (\upsilon^*)^{\frac{1}{u^*}})\gle (\varepsilon_2^*)^{\frac{1}{r^*}})\|^{{\mf A}^*}=
 \|\mi{reduced}^-(((\varepsilon_1^*)^{\frac{1}{r^*}}\mult (\upsilon^*)^{\frac{1}{u^*}})\gle (\varepsilon_2^*)^{\frac{1}{r^*}})\|^{{\mf A}^*}\fle                                           \linebreak[4]
 \|\mi{reduced}^+(((\varepsilon_1^*)^{\frac{1}{r^*}}\mult (\upsilon^*)^{\frac{1}{u^*}})\gle (\varepsilon_2^*)^{\frac{1}{r^*}})\|^{{\mf A}^*}=1$,
$\|\mi{reduced}^-(((\varepsilon_1^*)^{\frac{1}{r^*}}\mult (\upsilon^*)^{\frac{1}{u^*}})\gle (\varepsilon_2^*)^{\frac{1}{r^*}})\|^{{\mf A}^*}<
 \|\mi{reduced}^+(((\varepsilon_1^*)^{\frac{1}{r^*}}\mult (\upsilon^*)^{\frac{1}{u^*}})\gle (\varepsilon_2^*)^{\frac{1}{r^*}})\|^{{\mf A}^*}$,
$\|(\varepsilon_2^*)^{\frac{1}{r^*}}\|^{{\mf A}^*}=\left(\|\varepsilon_2^*\|^{{\mf A}^*}\right)^{\frac{1}{r^*}}\in (0,1]$,
$\|(\varepsilon_1^*)^{\frac{1}{r^*}}\mult (\upsilon^*)^{\frac{1}{u^*}}\|^{{\mf A}^*}=
 \left(\|\varepsilon_1^*\|^{{\mf A}^*}\right)^{\frac{1}{r^*}}\fswedge \left(\|\upsilon^*\|^{{\mf A}^*}\right)^{\frac{1}{u^*}}\underset{\text{(\ref{eq7iiii})}}{<} 
 \left(\|\varepsilon_2^*\|^{{\mf A}^*}\right)^{\frac{1}{r^*}}$,
$\varepsilon_1^*, \varepsilon_2^*\neq \gz$;
either $\varepsilon_1^*=\gu$,
$\left(\|\varepsilon_1^*\|^{{\mf A}^*}\right)^{\frac{1}{r^*}}\fswedge \left(\|\upsilon^*\|^{{\mf A}^*}\right)^{\frac{1}{u^*}}=
 \left(\|\gu\|^{{\mf A}^*}\right)^{\frac{1}{r^*}}\fswedge \left(\|\upsilon^*\|^{{\mf A}^*}\right)^{\frac{1}{u^*}}=
 \left(\|\upsilon^*\|^{{\mf A}^*}\right)^{\frac{1}{u^*}}<\left(\|\varepsilon_2^*\|^{{\mf A}^*}\right)^{\frac{1}{r^*}}$,
$\left(\|\upsilon^*\|^{{\mf A}^*}\right)^{\frac{1}{u^*}}\in (0,1)$,
$\|\upsilon^*\|^{{\mf A}^*}=\left(\|\upsilon^*\|^{{\mf A}^*}\right)^{\frac{u^*}{u^*}}\in (0,1)$,
$\|\varepsilon_2^*\|^{{\mf A}^*}\leq \|\varepsilon_1^*\|^{{\mf A}^*}=\|\gu\|^{{\mf A}^*}=1$;
or $\varepsilon_1^*\in \mi{GConj}_{{\mc A}^\gu}^{{\mc L}\cup \tilde{\mbb{W}}^*}$,
$\varepsilon_2^*\in \{\gu\}\cup \mi{GConj}_{{\mc A}^\gu}^{{\mc L}\cup \tilde{\mbb{W}}^*}$,
$\mi{atoms}(\varepsilon_1^*)\cup \mi{tcons}(\varepsilon_1^*)\cup \mi{qatoms}(\varepsilon_1^*),
 \mi{atoms}(\varepsilon_2^*)\cup \mi{tcons}(\varepsilon_2^*)\cup \mi{qatoms}(\varepsilon_2^*)\subseteq {\mc A}^\gu=\mi{atoms}(\mbb{S})\cup \{\gu\}\cup (\mi{tcons}(\mbb{S})\cap \overline{C}_{\mc L})\cup \mi{qatoms}(\mbb{S})$,
$\mi{tcons}(\varepsilon_1^*)\subseteq \mi{tcons}(\mbb{S})\cap \overline{C}_{\mc L}$, 
$\mi{atoms}(\varepsilon_1^*)\cup \mi{tcons}(\varepsilon_1^*)\cup \mi{qatoms}(\varepsilon_1^*)\subseteq \mi{atoms}(\mbb{S})\cup (\mi{tcons}(\mbb{S})\cap \overline{C}_{\mc L})\cup \mi{qatoms}(\mbb{S})$,
$\mi{tcons}(\varepsilon_2^*)\subseteq \{\gu\}\cup (\mi{tcons}(\mbb{S})\cap \overline{C}_{\mc L})$,
$\mi{tcons}(\varepsilon_1^*)\cap \mi{tcons}(\varepsilon_2^*)=(\mi{tcons}(\varepsilon_1^*)\cap \overline{C}_{\mc L})\cap (\mi{tcons}(\varepsilon_2^*)\cap (\{\gu\}\cup \overline{C}_{\mc L}))=
 (\mi{tcons}(\varepsilon_1^*)\cap \overline{C}_{\mc L})\cap (\mi{tcons}(\varepsilon_2^*)\cap \overline{C}_{\mc L})$,
$(\varepsilon_1^*\mult \delta(\alpha-1)^{r^*})\gle \varepsilon_2^*\in \mi{clo}$,
$(\mi{atoms}(\varepsilon_1^*)\cup \mi{tcons}(\varepsilon_1^*)\cup \mi{qatoms}(\varepsilon_1^*))\cap (\mi{atoms}(\varepsilon_2^*)\cup \mi{tcons}(\varepsilon_2^*)\cup \mi{qatoms}(\varepsilon_2^*))=
 (\mi{atoms}(\varepsilon_1^*)\cup (\mi{tcons}(\varepsilon_1^*)\cap \overline{C}_{\mc L})\cup \mi{qatoms}(\varepsilon_1^*))\cap 
 (\mi{atoms}(\varepsilon_2^*)\cup (\mi{tcons}(\varepsilon_2^*)\cap \overline{C}_{\mc L})\cup \mi{qatoms}(\varepsilon_2^*))=
 (\mi{atoms}(\varepsilon_1^*\mult \delta(\alpha-1)^{r^*})\cup (\mi{tcons}(\varepsilon_1^*\mult \delta(\alpha-1)^{r^*})\cap \overline{C}_{\mc L})\cup \mi{qatoms}(\varepsilon_1^*\mult \delta(\alpha-1)^{r^*}))\cap 
 (\mi{atoms}(\varepsilon_2^*)\cup (\mi{tcons}(\varepsilon_2^*)\cap \overline{C}_{\mc L})\cup \mi{qatoms}(\varepsilon_2^*))\overset{\text{(\ref{eq8aaa})}}{=\!\!=} \emptyset$,
either $\{\varepsilon_1^*,\varepsilon_2^*\}\subseteq \mi{GConj}_{\mi{tcons}(S)\cap \overline{C}_{\mc L}}^{\mc L}$ or $\{\varepsilon_1^*,\varepsilon_2^*\}\not\subseteq \mi{GConj}_{\mi{tcons}(S)\cap \overline{C}_{\mc L}}^{\mc L}$;
either $\{\varepsilon_1^*,\varepsilon_2^*\}\subseteq \mi{GConj}_{\mi{tcons}(S)\cap \overline{C}_{\mc L}}^{\mc L}$,
$\|\varepsilon_2^*\|^{{\mf A}^*}=\|\varepsilon_2^*\|^{{\mc V}_{\alpha-1}}=\underline{\varepsilon_2^*}\leq \|\varepsilon_1^*\|^{{\mf A}^*}=\|\varepsilon_1^*\|^{{\mc V}_{\alpha-1}}=\underline{\varepsilon_1^*}$,
$\left(\|\varepsilon_1^*\|^{{\mf A}^*}\right)^{\frac{1}{r^*}}\fswedge \left(\|\upsilon^*\|^{{\mf A}^*}\right)^{\frac{1}{u^*}}<\left(\|\varepsilon_2^*\|^{{\mf A}^*}\right)^{\frac{1}{r^*}}\leq 
 \left(\|\varepsilon_1^*\|^{{\mf A}^*}\right)^{\frac{1}{r^*}}$,
$1>\left(\|\upsilon^*\|^{{\mf A}^*}\right)^{\frac{1}{u^*}}\in (0,1]$,
$\|\upsilon^*\|^{{\mf A}^*}=\left(\|\upsilon^*\|^{{\mf A}^*}\right)^{\frac{u^*}{u^*}}\in (0,1)$;
or $\{\varepsilon_1^*,\varepsilon_2^*\}\not\subseteq \mi{GConj}_{\mi{tcons}(S)\cap \overline{C}_{\mc L}}^{\mc L}$;
by (\ref{eq8l}b) for $\varepsilon_2^*$ and $\varepsilon_1^*$, either $\varepsilon_2^*\gleq \varepsilon_1^*\in \mbb{S}$ or $\varepsilon_1^*\gle \varepsilon_2^*\in \mbb{S}$;
either ${\mf A}^*\models \varepsilon_2^*\gleq \varepsilon_1^*\in \mbb{S}$,
$\|\varepsilon_2^*\gleq \varepsilon_1^*\|^{{\mf A}^*}=\|\varepsilon_2^*\|^{{\mf A}^*}\fleq \|\varepsilon_1^*\|^{{\mf A}^*}=1$,
$\|\varepsilon_2^*\|^{{\mf A}^*}\leq \|\varepsilon_1^*\|^{{\mf A}^*}$,
$\left(\|\varepsilon_1^*\|^{{\mf A}^*}\right)^{\frac{1}{r^*}}\fswedge \left(\|\upsilon^*\|^{{\mf A}^*}\right)^{\frac{1}{u^*}}<\left(\|\varepsilon_2^*\|^{{\mf A}^*}\right)^{\frac{1}{r^*}}\leq 
 \left(\|\varepsilon_1^*\|^{{\mf A}^*}\right)^{\frac{1}{r^*}}$,
$1>\left(\|\upsilon^*\|^{{\mf A}^*}\right)^{\frac{1}{u^*}}\in (0,1]$,
$\|\upsilon^*\|^{{\mf A}^*}=\left(\|\upsilon^*\|^{{\mf A}^*}\right)^{\frac{u^*}{u^*}}\in (0,1)$;
or $\varepsilon_1^*\gle \varepsilon_2^*\in \mbb{S}$,
${\mc A}^\gu=\mi{atoms}(\mbb{S})\cup \{\gu\}\cup (\mi{tcons}(\mbb{S})\cap \overline{C}_{\mc L})\cup \mi{qatoms}(\mbb{S})\subseteq
             \mi{GAtom}_{{\mc L}\cup \tilde{\mbb{W}}^*}\cup \{\gu\}\cup \overline{C}_{\mc L}\cup \mi{GQAtom}_{{\mc L}\cup \tilde{\mbb{W}}^*}$,
$\varepsilon_1^*\gle \varepsilon_2^*\in \mi{GOrdLit}_{{\mc A}^\gu}^{{\mc L}\cup \tilde{\mbb{W}}^*}\subseteq
                                        \mi{GOrdLit}_{\mi{GAtom}_{{\mc L}\cup \tilde{\mbb{W}}^*}\cup \{\gu\}\cup \overline{C}_{\mc L}\cup \mi{GQAtom}_{{\mc L}\cup \tilde{\mbb{W}}^*}}^{{\mc L}\cup \tilde{\mbb{W}}^*}$,
$\varepsilon_1^*\neq \gu$,
$\varepsilon_1^*\not\sqsubseteq \varepsilon_2^*$;
$\varepsilon_1^*\gle \varepsilon_2^*$ is not a contradiction or a tautology;
$\{\gz\gle a \,|\, a\in \mi{atoms}(\varepsilon_1^*)\cup \mi{qatoms}(\varepsilon_1^*)\cup \mi{atoms}(\varepsilon_2^*)\cup \mi{qatoms}(\varepsilon_2^*)\}\subseteq \mbb{S}$;
$\{\varepsilon_1^*\gle \varepsilon_2^*\}\subseteq \mbb{S}$ is guarded with respect to $\mbb{S}$;
$\varepsilon_1^*\gle \varepsilon_2^*\in \langle \mbb{S}\rangle$,
$\varepsilon_1^*\gle \varepsilon_2^*=\mi{reduced}(\varepsilon_1^*\gle \varepsilon_2^*)\in \mi{clo}$;
by (\ref{eq8f}e) for $\alpha-1<\xi\leq \omega$, $\|\varepsilon_1^*\|^{{\mc V}_{\alpha-1}}<\|\varepsilon_2^*\|^{{\mc V}_{\alpha-1}}$, which is a contradiction with $\|\varepsilon_2^*\|^{{\mc V}_{\alpha-1}}\leq \|\varepsilon_1^*\|^{{\mc V}_{\alpha-1}}$;
$\|\upsilon^*\|^{{\mf A}^*}\in (0,1)$, $\|\varepsilon_2^*\|^{{\mf A}^*}\leq \|\varepsilon_1^*\|^{{\mf A}^*}$;
$\|\upsilon^*\|^{{\mf A}^*}\in (0,1)$, $\|\varepsilon_2^*\|^{{\mf A}^*}\leq \|\varepsilon_1^*\|^{{\mf A}^*}$;
$\|\upsilon^*\|^{{\mf A}^*}\in (0,1)$, $\|\varepsilon_2^*\|^{{\mf A}^*}\leq \|\varepsilon_1^*\|^{{\mf A}^*}$,
$\|\upsilon^*\|^{{\mf A}^*}<\|\gu\|^{{\mf A}^*}=1$,
$\upsilon^*\neq \gu$,
$\upsilon^*\in \mi{GConj}_{{\mc A}^\gu}^{{\mc L}\cup \tilde{\mbb{W}}^*}$,
$\mi{tcons}(\upsilon^*)\subseteq \mi{tcons}(\mbb{S})\cap \overline{C}_{\mc L}\subseteq \mi{dom}({\mc V}_{\alpha-1})$, 
$\mi{atoms}(\upsilon^*)\cup \mi{tcons}(\upsilon^*)\cup \mi{qatoms}(\upsilon^*)\subseteq \mi{atoms}(\mbb{S})\cup (\mi{tcons}(\mbb{S})\cap \overline{C}_{\mc L})\cup \mi{qatoms}(\mbb{S})$;
there exists $b^*\in \mi{atoms}(\upsilon^*)\cup \mi{tcons}(\upsilon^*)\cup \mi{qatoms}(\upsilon^*)\subseteq 
                     \mi{dom}({\mc V}_{\alpha-1})\cap (\mi{atoms}(\mbb{S})\cup (\mi{tcons}(\mbb{S})\cap \overline{C}_{\mc L})\cup \mi{qatoms}(\mbb{S}))$ satisfying $\|b^*\|^{{\mf A}^*}\in (0,1)$;
$\frac{\|\varepsilon_2^*\|^{{\mf A}^*}}
      {\|\varepsilon_1^*\|^{{\mf A}^*}}\in (0,1]$;
there exists $v_b^*\in \mbb{R}_0^+$ satisfying $\left(\frac{\|\varepsilon_2^*\|^{{\mf A}^*}}
                                                           {\|\varepsilon_1^*\|^{{\mf A}^*}}\right)^{\frac{1}{r^*}}=\left(\|b^*\|^{{\mf A}^*}\right)^{v_b^*}\in (0,1]$;
${\mf A}^*\models ((\varepsilon_1^*)^{\frac{1}{r^*}}\mult \delta(\alpha-1))\gle (\varepsilon_2^*)^{\frac{1}{r^*}}\in \mi{clo}$,
$\|((\varepsilon_1^*)^{\frac{1}{r^*}}\mult \delta(\alpha-1))\gle (\varepsilon_2^*)^{\frac{1}{r^*}}\|^{{\mf A}^*}=
 \left(\|\varepsilon_1^*\|^{{\mf A}^*}\right)^{\frac{1}{r^*}}\fswedge \|\delta(\alpha-1)\|^{{\mf A}^*}\fle \left(\|\varepsilon_2^*\|^{{\mf A}^*}\right)^{\frac{1}{r^*}}=1$,
$\left(\|\varepsilon_1^*\|^{{\mf A}^*}\right)^{\frac{1}{r^*}}\fswedge \|\delta(\alpha-1)\|^{{\mf A}^*}<\left(\|\varepsilon_2^*\|^{{\mf A}^*}\right)^{\frac{1}{r^*}}$,
$\|\delta(\alpha-1)\|^{{\mf A}^*}\in (0,1]$,
$\|\delta(\alpha-1)\|^{{\mf A}^*}<\frac{\left(\|\varepsilon_2^*\|^{{\mf A}^*}\right)^{\frac{1}{r^*}}}
                                       {\left(\|\varepsilon_1^*\|^{{\mf A}^*}\right)^{\frac{1}{r^*}}}=\left(\frac{\|\varepsilon_2^*\|^{{\mf A}^*}}
                                                                                                                 {\|\varepsilon_1^*\|^{{\mf A}^*}}\right)^{\frac{1}{r^*}}\in (0,1]$;
there exists $w_b^*\in \mbb{R}^+$ satisfying $\|\delta(\alpha-1)\|^{{\mf A}^*}=\left(\|b^*\|^{{\mf A}^*}\right)^{w_b^*}\in (0,1)$.

Case 5.2.2:
$\bigfvee \mbb{D}_{\alpha-1}\geq \bigfvee \mbb{DE}_{\alpha-1}$.
Then ${\mf A}^*\models \mbb{S}$,
${\mf A}^*\models \langle \mbb{S}\rangle$,
${\mf A}^*\models \mi{clo}$,
$\mi{atoms}(\varepsilon_1^*)\cup \mi{qatoms}(\varepsilon_1^*), \mi{atoms}(\varepsilon_2^*)\cup \mi{qatoms}(\varepsilon_2^*)\subseteq \mi{dom}({\mc V}_{\alpha-1})$,
$\|\varepsilon_1^*\|^{{\mc V}_{\alpha-1}}, \|\varepsilon_1^*\|^{{\mf A}^*}, \left(\|\varepsilon_1^*\|^{{\mf A}^*}\right)^{\frac{1}{r^*}}, \|\varepsilon_2^*\|^{{\mf A}^*}\in (0,1]$,
$\bigfvee \mbb{D}_{\alpha-1}=\mi{max}(\bigfvee \mbb{DE}_{\alpha-1},\bigfvee \mbb{D}_{\alpha-1})=\left(\frac{\|\varepsilon_2^*\|^{{\mc V}_{\alpha-1}}}
                                                                                                           {\|\varepsilon_1^*\|^{{\mc V}_{\alpha-1}}}\right)^{\frac{1}{r^*}}\in (0,1]$,
$\bigfvee \emptyset=0$,
$\mbb{D}_{\alpha-1}\neq \emptyset$;
there exists $\upsilon^*\gle \delta(\alpha-1)^{u^*}\in \langle \mbb{S}\rangle\cup \mi{clo}$, 
$\upsilon^*\in \{\gz\}\cup \mi{GConj}_{\mc A}^{{\mc L}\cup \tilde{\mbb{W}}^*}$,
$\mi{atoms}(\upsilon^*)\cup \mi{qatoms}(\upsilon^*)\subseteq \mi{dom}({\mc V}_{\alpha-1})$, 
$u^*\in \mbb{Q}^+$, satisfying
$0<\left(\|\upsilon^*\|^{{\mc V}_{\alpha-1}}\right)^{\frac{1}{u^*}}\in \mbb{D}_{\alpha-1}\underset{\text{(\ref{eq8jj}b)}}{\subseteq} [0,1)$;
${\mc V}_{\alpha-1}(\gz)=0<\|\upsilon^*\|^{{\mc V}_{\alpha-1}}=\left(\|\upsilon^*\|^{{\mc V}_{\alpha-1}}\right)^{\frac{u^*}{u^*}}\in (0,1)$,
$\upsilon^*\neq \gz$,
$\upsilon^*\in \mi{GConj}_{{\mc A}^\gu}^{{\mc L}\cup \tilde{\mbb{W}}^*}=\mi{GConj}_{\mc A}^{{\mc L}\cup \tilde{\mbb{W}}^*}$,
$\mi{atoms}(\upsilon^*)\cup \mi{tcons}(\upsilon^*)\cup \mi{qatoms}(\upsilon^*)\subseteq {\mc A}^\gu=\mi{atoms}(\mbb{S})\cup \{\gu\}\cup (\mi{tcons}(\mbb{S})\cap \overline{C}_{\mc L})\cup \mi{qatoms}(\mbb{S})$,
$\mi{tcons}(\upsilon^*)\subseteq \mi{tcons}(\mbb{S})\cap \overline{C}_{\mc L}\subseteq \mi{dom}({\mc V}_{\alpha-1})$, 
$\mi{atoms}(\upsilon^*)\cup \mi{tcons}(\upsilon^*)\cup \mi{qatoms}(\upsilon^*)\subseteq \mi{atoms}(\mbb{S})\cup (\mi{tcons}(\mbb{S})\cap \overline{C}_{\mc L})\cup \mi{qatoms}(\mbb{S})$;
for all $c\in \mi{tcons}(\upsilon^*)\subseteq \mi{tcons}(\mbb{S})\cap \overline{C}_{\mc L}$,
$\|c\|^{{\mf A}^*}=\underline{c}\in C_{\mc L}\subseteq (0,1)$;
for all $a\in \mi{atoms}(\upsilon^*)\cup \mi{qatoms}(\upsilon^*)\subseteq \mi{atoms}(\mbb{S})\cup \mi{qatoms}(\mbb{S}))$,
${\mc V}_{\alpha-1}(a)\in (0,1]$;
by (\ref{eq8az}), either $a\geql \gz\in \mbb{S}$ or $\gz\gle a\in \mbb{S}$;
either $a\geql \gz\in \mbb{S}$,
$a\geql \gz\in \langle \mbb{S}\rangle$,
$\mi{dom}({\mc V}_{\alpha-1})=\mi{tcons}(\mbb{S})\cup \delta[\alpha-1]$,
$a\in \delta[\alpha-1]$;
by (\ref{eq8f}f) for $\alpha-1<\xi\leq \omega$, ${\mc V}_{\alpha-1}(a)=0$, which is a contradiction with ${\mc V}_{\alpha-1}(a)\in (0,1]$;
or $\gz\gle a\in \mbb{S}$;
${\mf A}^*\models \gz\gle a\in \mbb{S}$,
$\|\gz\gle a\|^{{\mf A}^*}=\|\gz\|^{{\mf A}^*}\fle \|a\|^{{\mf A}^*}=1$,
$\|\gz\|^{{\mf A}^*}=0<\|a\|^{{\mf A}^*}\in (0,1]$;
$\{\gz\gle a \,|\, a\in \mi{atoms}(\upsilon^*)\cup \mi{qatoms}(\upsilon^*)\}\subseteq \mbb{S}$,
$\|\upsilon^*\|^{{\mf A}^*}\in (0,1]$,
${\mf A}^*\models \upsilon^*\gle \delta(\alpha-1)^{u^*}\in \langle \mbb{S}\rangle\cup \mi{clo}$,
$\|\upsilon^*\gle \delta(\alpha-1)^{u^*}\|^{{\mf A}^*}=\|\upsilon^*\|^{{\mf A}^*}\fle \left(\|\delta(\alpha-1)\|^{{\mf A}^*}\right)^{u^*}=1$,
$\|\upsilon^*\|^{{\mf A}^*}<\left(\|\delta(\alpha-1)\|^{{\mf A}^*}\right)^{u^*}$,
$\|\upsilon^*\|^{{\mf A}^*}\in (0,1)$;
there exists $b^*\in \mi{atoms}(\upsilon^*)\cup \mi{tcons}(\upsilon^*)\cup \mi{qatoms}(\upsilon^*)\subseteq 
                     \mi{dom}({\mc V}_{\alpha-1})\cap (\mi{atoms}(\mbb{S})\cup (\mi{tcons}(\mbb{S})\cap \overline{C}_{\mc L})\cup \mi{qatoms}(\mbb{S}))$ satisfying $\|b^*\|^{{\mf A}^*}\in (0,1)$;
either $\varepsilon_1^*=\gu$,
$\|\varepsilon_2^*\|^{{\mf A}^*}\leq \|\varepsilon_1^*\|^{{\mf A}^*}=\|\gu\|^{{\mf A}^*}=1$;
or $\varepsilon_1^*\in \mi{GConj}_{{\mc A}^\gu}^{{\mc L}\cup \tilde{\mbb{W}}^*}$,
$\varepsilon_2^*\in \{\gu\}\cup \mi{GConj}_{{\mc A}^\gu}^{{\mc L}\cup \tilde{\mbb{W}}^*}$,
$\mi{atoms}(\varepsilon_1^*)\cup \mi{tcons}(\varepsilon_1^*)\cup \mi{qatoms}(\varepsilon_1^*),
 \mi{atoms}(\varepsilon_2^*)\cup \mi{tcons}(\varepsilon_2^*)\cup \mi{qatoms}(\varepsilon_2^*)\subseteq {\mc A}^\gu=\mi{atoms}(\mbb{S})\cup \{\gu\}\cup (\mi{tcons}(\mbb{S})\cap \overline{C}_{\mc L})\cup \mi{qatoms}(\mbb{S})$,
$\mi{tcons}(\varepsilon_1^*)\subseteq \mi{tcons}(\mbb{S})\cap \overline{C}_{\mc L}$, 
$\mi{atoms}(\varepsilon_1^*)\cup \mi{tcons}(\varepsilon_1^*)\cup \mi{qatoms}(\varepsilon_1^*)\subseteq \mi{atoms}(\mbb{S})\cup (\mi{tcons}(\mbb{S})\cap \overline{C}_{\mc L})\cup \mi{qatoms}(\mbb{S})$,
$\mi{tcons}(\varepsilon_2^*)\subseteq \{\gu\}\cup (\mi{tcons}(\mbb{S})\cap \overline{C}_{\mc L})$,
$\mi{tcons}(\varepsilon_1^*)\cap \mi{tcons}(\varepsilon_2^*)=(\mi{tcons}(\varepsilon_1^*)\cap \overline{C}_{\mc L})\cap (\mi{tcons}(\varepsilon_2^*)\cap (\{\gu\}\cup \overline{C}_{\mc L}))=
 (\mi{tcons}(\varepsilon_1^*)\cap \overline{C}_{\mc L})\cap (\mi{tcons}(\varepsilon_2^*)\cap \overline{C}_{\mc L})$,
$(\varepsilon_1^*\mult \delta(\alpha-1)^{r^*})\gle \varepsilon_2^*\in \mi{clo}$,
$(\mi{atoms}(\varepsilon_1^*)\cup \mi{tcons}(\varepsilon_1^*)\cup \mi{qatoms}(\varepsilon_1^*))\cap (\mi{atoms}(\varepsilon_2^*)\cup \mi{tcons}(\varepsilon_2^*)\cup \mi{qatoms}(\varepsilon_2^*))=
 (\mi{atoms}(\varepsilon_1^*)\cup (\mi{tcons}(\varepsilon_1^*)\cap \overline{C}_{\mc L})\cup \mi{qatoms}(\varepsilon_1^*))\cap 
 (\mi{atoms}(\varepsilon_2^*)\cup (\mi{tcons}(\varepsilon_2^*)\cap \overline{C}_{\mc L})\cup \mi{qatoms}(\varepsilon_2^*))=
 (\mi{atoms}(\varepsilon_1^*\mult \delta(\alpha-1)^{r^*})\cup (\mi{tcons}(\varepsilon_1^*\mult \delta(\alpha-1)^{r^*})\cap \overline{C}_{\mc L})\cup \mi{qatoms}(\varepsilon_1^*\mult \delta(\alpha-1)^{r^*}))\cap 
 (\mi{atoms}(\varepsilon_2^*)\cup (\mi{tcons}(\varepsilon_2^*)\cap \overline{C}_{\mc L})\cup \mi{qatoms}(\varepsilon_2^*))\overset{\text{(\ref{eq8aaa})}}{=\!\!=} \emptyset$,
either $\{\varepsilon_1^*,\varepsilon_2^*\}\subseteq \mi{GConj}_{\mi{tcons}(S)\cap \overline{C}_{\mc L}}^{\mc L}$ or $\{\varepsilon_1^*,\varepsilon_2^*\}\not\subseteq \mi{GConj}_{\mi{tcons}(S)\cap \overline{C}_{\mc L}}^{\mc L}$;
either $\{\varepsilon_1^*,\varepsilon_2^*\}\subseteq \mi{GConj}_{\mi{tcons}(S)\cap \overline{C}_{\mc L}}^{\mc L}$,
$\|\varepsilon_2^*\|^{{\mf A}^*}=\|\varepsilon_2^*\|^{{\mc V}_{\alpha-1}}=\underline{\varepsilon_2^*}\leq \|\varepsilon_1^*\|^{{\mf A}^*}=\|\varepsilon_1^*\|^{{\mc V}_{\alpha-1}}=\underline{\varepsilon_1^*}$;
or $\{\varepsilon_1^*,\varepsilon_2^*\}\not\subseteq \mi{GConj}_{\mi{tcons}(S)\cap \overline{C}_{\mc L}}^{\mc L}$;
by (\ref{eq8l}b) for $\varepsilon_2^*$ and $\varepsilon_1^*$, either $\varepsilon_2^*\gleq \varepsilon_1^*\in \mbb{S}$ or $\varepsilon_1^*\gle \varepsilon_2^*\in \mbb{S}$;
either ${\mf A}^*\models \varepsilon_2^*\gleq \varepsilon_1^*\in \mbb{S}$,
$\|\varepsilon_2^*\gleq \varepsilon_1^*\|^{{\mf A}^*}=\|\varepsilon_2^*\|^{{\mf A}^*}\fleq \|\varepsilon_1^*\|^{{\mf A}^*}=1$,
$\|\varepsilon_2^*\|^{{\mf A}^*}\leq \|\varepsilon_1^*\|^{{\mf A}^*}$;
or $\varepsilon_1^*\gle \varepsilon_2^*\in \mbb{S}$,
${\mc A}^\gu=\mi{atoms}(\mbb{S})\cup \{\gu\}\cup (\mi{tcons}(\mbb{S})\cap \overline{C}_{\mc L})\cup \mi{qatoms}(\mbb{S})\subseteq
             \mi{GAtom}_{{\mc L}\cup \tilde{\mbb{W}}^*}\cup \{\gu\}\cup \overline{C}_{\mc L}\cup \mi{GQAtom}_{{\mc L}\cup \tilde{\mbb{W}}^*}$,
$\varepsilon_1^*\gle \varepsilon_2^*\in \mi{GOrdLit}_{{\mc A}^\gu}^{{\mc L}\cup \tilde{\mbb{W}}^*}\subseteq
                                        \mi{GOrdLit}_{\mi{GAtom}_{{\mc L}\cup \tilde{\mbb{W}}^*}\cup \{\gu\}\cup \overline{C}_{\mc L}\cup \mi{GQAtom}_{{\mc L}\cup \tilde{\mbb{W}}^*}}^{{\mc L}\cup \tilde{\mbb{W}}^*}$,
$\varepsilon_1^*, \varepsilon_2^*\neq \gz$,
$\varepsilon_1^*\neq \gu$,
$\varepsilon_1^*\not\sqsubseteq \varepsilon_2^*$;
$\varepsilon_1^*\gle \varepsilon_2^*$ is not a contradiction or a tautology;
$\{\gz\gle a \,|\, a\in \mi{atoms}(\varepsilon_1^*)\cup \mi{qatoms}(\varepsilon_1^*)\cup \mi{atoms}(\varepsilon_2^*)\cup \mi{qatoms}(\varepsilon_2^*)\}\subseteq \mbb{S}$;
$\{\varepsilon_1^*\gle \varepsilon_2^*\}\subseteq \mbb{S}$ is guarded with respect to $\mbb{S}$;
$\varepsilon_1^*\gle \varepsilon_2^*\in \langle \mbb{S}\rangle$,
$\varepsilon_1^*\gle \varepsilon_2^*=\mi{reduced}(\varepsilon_1^*\gle \varepsilon_2^*)\in \mi{clo}$;
by (\ref{eq8f}e) for $\alpha-1<\xi\leq \omega$, $\|\varepsilon_1^*\|^{{\mc V}_{\alpha-1}}<\|\varepsilon_2^*\|^{{\mc V}_{\alpha-1}}$, which is a contradiction with $\|\varepsilon_2^*\|^{{\mc V}_{\alpha-1}}\leq \|\varepsilon_1^*\|^{{\mc V}_{\alpha-1}}$;
$\|\varepsilon_2^*\|^{{\mf A}^*}\leq \|\varepsilon_1^*\|^{{\mf A}^*}$;
$\|\varepsilon_2^*\|^{{\mf A}^*}\leq \|\varepsilon_1^*\|^{{\mf A}^*}$,
$\frac{\|\varepsilon_2^*\|^{{\mf A}^*}}
      {\|\varepsilon_1^*\|^{{\mf A}^*}}\in (0,1]$;
there exists $v_b^*\in \mbb{R}_0^+$ satisfying $\left(\frac{\|\varepsilon_2^*\|^{{\mf A}^*}}
                                                           {\|\varepsilon_1^*\|^{{\mf A}^*}}\right)^{\frac{1}{r^*}}=\left(\|b^*\|^{{\mf A}^*}\right)^{v_b^*}\in (0,1]$;
${\mf A}^*\models ((\varepsilon_1^*)^{\frac{1}{r^*}}\mult \delta(\alpha-1))\gle (\varepsilon_2^*)^{\frac{1}{r^*}}\in \mi{clo}$,
$\|((\varepsilon_1^*)^{\frac{1}{r^*}}\mult \delta(\alpha-1))\gle (\varepsilon_2^*)^{\frac{1}{r^*}}\|^{{\mf A}^*}=
 \left(\|\varepsilon_1^*\|^{{\mf A}^*}\right)^{\frac{1}{r^*}}\fswedge \|\delta(\alpha-1)\|^{{\mf A}^*}\fle \left(\|\varepsilon_2^*\|^{{\mf A}^*}\right)^{\frac{1}{r^*}}=1$,
$\left(\|\varepsilon_1^*\|^{{\mf A}^*}\right)^{\frac{1}{r^*}}\fswedge \|\delta(\alpha-1)\|^{{\mf A}^*}<\left(\|\varepsilon_2^*\|^{{\mf A}^*}\right)^{\frac{1}{r^*}}$,
$\|\delta(\alpha-1)\|^{{\mf A}^*}\in (0,1]$,
$\|\delta(\alpha-1)\|^{{\mf A}^*}<\frac{\left(\|\varepsilon_2^*\|^{{\mf A}^*}\right)^{\frac{1}{r^*}}}
                                       {\left(\|\varepsilon_1^*\|^{{\mf A}^*}\right)^{\frac{1}{r^*}}}=\left(\frac{\|\varepsilon_2^*\|^{{\mf A}^*}}
                                                                                                                 {\|\varepsilon_1^*\|^{{\mf A}^*}}\right)^{\frac{1}{r^*}}\in (0,1]$;
there exists $w_b^*\in \mbb{R}^+$ satisfying $\|\delta(\alpha-1)\|^{{\mf A}^*}=\left(\|b^*\|^{{\mf A}^*}\right)^{w_b^*}\in (0,1)$.

So, in both Cases 5.2.1 and 5.2.2,
${\mf A}^*\models \mbb{S}$,
$\mi{atoms}(\varepsilon_1^*)\cup \mi{qatoms}(\varepsilon_1^*), \mi{atoms}(\varepsilon_2^*)\cup \mi{qatoms}(\varepsilon_2^*)\subseteq \mi{dom}({\mc V}_{\alpha-1})$,
$\|\varepsilon_1^*\|^{{\mc V}_{\alpha-1}}, \left(\|\varepsilon_1^*\|^{{\mc V}_{\alpha-1}}\right)^{\frac{1}{r^*}}, 
 \|\varepsilon_1^*\|^{{\mf A}^*}, \left(\|\varepsilon_1^*\|^{{\mf A}^*}\right)^{\frac{1}{r^*}},
 \|\varepsilon_2^*\|^{{\mc V}_{\alpha-1}}, \left(\|\varepsilon_2^*\|^{{\mc V}_{\alpha-1}}\right)^{\frac{1}{r^*}}\in (0,1]$,
$\{\gz\gle a \,|\, a\in \mi{atoms}(\upsilon^*)\cup \mi{qatoms}(\upsilon^*)\}\subseteq \mbb{S}$,
$b^*\in \mi{atoms}(\upsilon^*)\cup \mi{tcons}(\upsilon^*)\cup \mi{qatoms}(\upsilon^*)\subseteq 
        \mi{dom}({\mc V}_{\alpha-1})\cap (\mi{atoms}(\mbb{S})\cup (\mi{tcons}(\mbb{S})\cap \overline{C}_{\mc L})\cup \mi{qatoms}(\mbb{S}))$, $\|b^*\|^{{\mf A}^*}\in (0,1)$,
$v_b^*\in \mbb{R}_0^+$, $\left(\frac{\|\varepsilon_2^*\|^{{\mf A}^*}}
                                    {\|\varepsilon_1^*\|^{{\mf A}^*}}\right)^{\frac{1}{r^*}}=\left(\|b^*\|^{{\mf A}^*}\right)^{v_b^*}\in (0,1]$,
$w_b^*\in \mbb{R}^+$, $\|\delta(\alpha-1)\|^{{\mf A}^*}=\left(\|b^*\|^{{\mf A}^*}\right)^{w_b^*}\in (0,1)$,
\begin{equation*}
\|\delta(\alpha-1)\|^{{\mf A}^*}=\left(\|b^*\|^{{\mf A}^*}\right)^{w_b^*}<\left(\frac{\|\varepsilon_2^*\|^{{\mf A}^*}}
                                                                                     {\|\varepsilon_1^*\|^{{\mf A}^*}}\right)^{\frac{1}{r^*}}=\left(\|b^*\|^{{\mf A}^*}\right)^{v_b^*};
\end{equation*}
$v_b^*<w_b^*$;
there exists $q_b^*\in \mbb{Q}^+$ satisfying $v_b^*<q_b^*<w_b^*$;
$(b^*)^{q_b^*}\in \mi{GConj}_{{\mc A}^\gu}^{{\mc L}\cup \tilde{\mbb{W}}^*}=\mi{GConj}_{\mc A}^{{\mc L}\cup \tilde{\mbb{W}}^*}$,
$\mi{atoms}((b^*)^{q_b^*})\cup \mi{qatoms}((b^*)^{q_b^*})=\mi{atoms}(b^*)\cup \mi{qatoms}(b^*)\subseteq \{b^*\}\subseteq \mi{dom}({\mc V}_{\alpha-1})$,
$\delta(\alpha-1)\in \mi{atoms}(\mbb{S})\cup \mi{qatoms}(\mbb{S})$,
$\delta(\alpha-1)\in \mi{GConj}_{{\mc A}^\gu}^{{\mc L}\cup \tilde{\mbb{W}}^*}$,
$\delta(\alpha-1)\not\in \mi{dom}({\mc V}_{\alpha-1})\supseteq \mi{atoms}(b^*)\cup \mi{qatoms}(b^*)$,
$\delta(\alpha-1)\neq b^*$,
$(\mi{atoms}(\delta(\alpha-1))\cup \mi{tcons}(\delta(\alpha-1))\cup \mi{qatoms}(\delta(\alpha-1)))\cap (\mi{atoms}((b^*)^{q_b^*})\cup \mi{tcons}((b^*)^{q_b^*})\cup \mi{qatoms}((b^*)^{q_b^*}))=
 \{\delta(\alpha-1)\}\cap \{b^*\}=\emptyset$,
$\delta(\alpha-1)\not\in \mi{tcons}(S)\cap \overline{C}_{\mc L}$,
$\delta(\alpha-1)\not\in \mi{GConj}_{\mi{tcons}(S)\cap \overline{C}_{\mc L}}^{\mc L}$;
by (\ref{eq8l}b) for $(b^*)^{q_b^*}$ and $\delta(\alpha-1)$, either $(b^*)^{q_b^*}\gleq \delta(\alpha-1)\in \mbb{S}$ or $\delta(\alpha-1)\gle (b^*)^{q_b^*}\in \mbb{S}$;
either ${\mf A}^*\models (b^*)^{q_b^*}\gleq \delta(\alpha-1)\in \mbb{S}$,
$\|(b^*)^{q_b^*}\gleq \delta(\alpha-1)\|^{{\mf A}^*}=\|(b^*)^{q_b^*}\|^{{\mf A}^*}\fleq \|\delta(\alpha-1)\|^{{\mf A}^*}=1$,
$\|(b^*)^{q_b^*}\|^{{\mf A}^*}=\left(\|b^*\|^{{\mf A}^*}\right)^{q_b^*}\leq \|\delta(\alpha-1)\|^{{\mf A}^*}=\left(\|b^*\|^{{\mf A}^*}\right)^{w_b^*}$,
$w_b^*\leq q_b^*$, which is a contradiction with $q_b^*<w_b^*$;
or $\delta(\alpha-1)\gle (b^*)^{q_b^*}\in \mbb{S}$;
$\delta(\alpha-1)\gle (b^*)^{q_b^*}\in \mbb{S}$,
$\delta(\alpha-1), (b^*)^{q_b^*}\not\in \{\gz,\gu\}$,
$\delta(\alpha-1)\not\sqsubseteq (b^*)^{q_b^*}$;
$\delta(\alpha-1)\gle (b^*)^{q_b^*}$ is not a contradiction or a tautology;
$\gz\gle \delta(\alpha-1)\in \mbb{S}$;
if $b^*\in \mi{atoms}(\upsilon^*)\cup \mi{qatoms}(\upsilon^*)$, $\gz\gle b^*\in \mbb{S}$;
$\{\delta(\alpha-1)\gle (b^*)^{q_b^*}\}\subseteq \mbb{S}$ is guarded with respect to $\mbb{S}$;
$\delta(\alpha-1)\gle (b^*)^{q_b^*}\in \langle \mbb{S}\rangle$,
$\delta(\alpha-1)\gle (b^*)^{q_b^*}=\mi{reduced}(\delta(\alpha-1)\gle (b^*)^{q_b^*})\in \mi{clo}$,
$\|(b^*)^{q_b^*}\|^{{\mc V}_{\alpha-1}}={\mc V}_{\alpha-1}(b^*)^{q_b^*}\in \mbb{U}_{\alpha-1}$,
$\bigfwedge \mbb{U}_{\alpha-1}=\left(\frac{\|\varepsilon_2^*\|^{{\mc V}_{\alpha-1}}}
                                          {\|\varepsilon_1^*\|^{{\mc V}_{\alpha-1}}}\right)^{\frac{1}{r^*}}\leq {\mc V}_{\alpha-1}(b^*)^{q_b^*}$,
\begin{equation*}
\|(b^*)^{q_b^*}\|^{{\mf A}^*}=\left(\|b^*\|^{{\mf A}^*}\right)^{q_b^*}<\frac{\left(\|\varepsilon_2^*\|^{{\mf A}^*}\right)^{\frac{1}{r^*}}}
                                                                            {\left(\|\varepsilon_1^*\|^{{\mf A}^*}\right)^{\frac{1}{r^*}}}=
                                                                       \left(\frac{\|\varepsilon_2^*\|^{{\mf A}^*}}
                                                                                  {\|\varepsilon_1^*\|^{{\mf A}^*}}\right)^{\frac{1}{r^*}}=\left(\|b^*\|^{{\mf A}^*}\right)^{v_b^*},
\end{equation*}
$((\varepsilon_1^*)^{\frac{1}{r^*}}\mult (b^*)^{q_b^*})\gle (\varepsilon_2^*)^{\frac{1}{r^*}}\overset{\text{(\ref{eq7i})}}{=\!\!=}
 (\mi{reduced}^-(((\varepsilon_1^*)^{\frac{1}{r^*}}\mult (b^*)^{q_b^*})\gle (\varepsilon_2^*)^{\frac{1}{r^*}})\mult \varepsilon')\gle
 (\mi{reduced}^+(((\varepsilon_1^*)^{\frac{1}{r^*}}\mult (b^*)^{q_b^*})\gle (\varepsilon_2^*)^{\frac{1}{r^*}})\mult \varepsilon')$,
$\mi{reduced}^-(((\varepsilon_1^*)^{\frac{1}{r^*}}\mult (b^*)^{q_b^*})\gle (\varepsilon_2^*)^{\frac{1}{r^*}}),
 \mi{reduced}^+(((\varepsilon_1^*)^{\frac{1}{r^*}}\mult (b^*)^{q_b^*})\gle (\varepsilon_2^*)^{\frac{1}{r^*}}),
 \varepsilon'\in \{\gu\}\cup \mi{GConj}_{{\mc A}^\gu}^{{\mc L}\cup \tilde{\mbb{W}}^*}$,
$(\varepsilon_1^*)^{\frac{1}{r^*}}\mult (b^*)^{q_b^*}=\mi{reduced}^-(((\varepsilon_1^*)^{\frac{1}{r^*}}\mult (b^*)^{q_b^*})\gle (\varepsilon_2^*)^{\frac{1}{r^*}})\mult \varepsilon'$,
$(\varepsilon_2^*)^{\frac{1}{r^*}}=\mi{reduced}^+(((\varepsilon_1^*)^{\frac{1}{r^*}}\mult (b^*)^{q_b^*})\gle (\varepsilon_2^*)^{\frac{1}{r^*}})\mult \varepsilon'$,
\begin{alignat*}{1}
& \|(\varepsilon_1^*)^{\frac{1}{r^*}}\mult (b^*)^{q_b^*}\|^{{\mf A}^*}=\left(\|\varepsilon_1^*\|^{{\mf A}^*}\right)^{\frac{1}{r^*}}\fswedge \left(\|b^*\|^{{\mf A}^*}\right)^{q_b^*}= \\
& \|\mi{reduced}^-(((\varepsilon_1^*)^{\frac{1}{r^*}}\mult (b^*)^{q_b^*})\gle (\varepsilon_2^*)^{\frac{1}{r^*}})\mult \varepsilon'\|^{{\mf A}^*}= \\
& \|\mi{reduced}^-(((\varepsilon_1^*)^{\frac{1}{r^*}}\mult (b^*)^{q_b^*})\gle (\varepsilon_2^*)^{\frac{1}{r^*}})\|^{{\mf A}^*}\fswedge \|\varepsilon'\|^{{\mf A}^*}< \\
& \|(\varepsilon_2^*)^{\frac{1}{r^*}}\|^{{\mf A}^*}=\left(\|\varepsilon_2^*\|^{{\mf A}^*}\right)^{\frac{1}{r^*}}=
  \|\mi{reduced}^+(((\varepsilon_1^*)^{\frac{1}{r^*}}\mult (b^*)^{q_b^*})\gle (\varepsilon_2^*)^{\frac{1}{r^*}})\mult \varepsilon'\|^{{\mf A}^*}= \\
& \|\mi{reduced}^+(((\varepsilon_1^*)^{\frac{1}{r^*}}\mult (b^*)^{q_b^*})\gle (\varepsilon_2^*)^{\frac{1}{r^*}})\|^{{\mf A}^*}\fswedge \|\varepsilon'\|^{{\mf A}^*},
\end{alignat*}
$\|\varepsilon'\|^{{\mf A}^*}\in (0,1]$,
$\|\mi{reduced}^-(((\varepsilon_1^*)^{\frac{1}{r^*}}\mult (b^*)^{q_b^*})\gle (\varepsilon_2^*)^{\frac{1}{r^*}})\|^{{\mf A}^*}<
 \|\mi{reduced}^+(((\varepsilon_1^*)^{\frac{1}{r^*}}\mult (b^*)^{q_b^*})\gle (\varepsilon_2^*)^{\frac{1}{r^*}})\|^{{\mf A}^*}\leq \|\gu\|^{{\mf A}^*}=1$,
$\mi{reduced}^-(((\varepsilon_1^*)^{\frac{1}{r^*}}\mult (b^*)^{q_b^*})\gle (\varepsilon_2^*)^{\frac{1}{r^*}})\neq \gu$,
$\mi{reduced}^-(((\varepsilon_1^*)^{\frac{1}{r^*}}\mult (b^*)^{q_b^*})\gle (\varepsilon_2^*)^{\frac{1}{r^*}})\in \mi{GConj}_{{\mc A}^\gu}^{{\mc L}\cup \tilde{\mbb{W}}^*}$,
$\mi{reduced}^-(((\varepsilon_1^*)^{\frac{1}{r^*}}\mult (b^*)^{q_b^*})\gle (\varepsilon_2^*)^{\frac{1}{r^*}}), \mi{reduced}^+(((\varepsilon_1^*)^{\frac{1}{r^*}}\mult (b^*)^{q_b^*})\gle (\varepsilon_2^*)^{\frac{1}{r^*}})\neq \gz$,
$\mi{reduced}(((\varepsilon_1^*)^{\frac{1}{r^*}}\mult (b^*)^{q_b^*})\gle (\varepsilon_2^*)^{\frac{1}{r^*}})=
 \mi{reduced}^-(((\varepsilon_1^*)^{\frac{1}{r^*}}\mult (b^*)^{q_b^*})\gle (\varepsilon_2^*)^{\frac{1}{r^*}})\gle \mi{reduced}^+(((\varepsilon_1^*)^{\frac{1}{r^*}}\mult (b^*)^{q_b^*})\gle (\varepsilon_2^*)^{\frac{1}{r^*}})$,
$\mi{atoms}(\mi{reduced}^-(((\varepsilon_1^*)^{\frac{1}{r^*}}\mult (b^*)^{q_b^*})\gle (\varepsilon_2^*)^{\frac{1}{r^*}}))\cup 
 \mi{tcons}(\mi{reduced}^-(((\varepsilon_1^*)^{\frac{1}{r^*}}\mult (b^*)^{q_b^*})\gle (\varepsilon_2^*)^{\frac{1}{r^*}}))\cup 
 \mi{qatoms}(\mi{reduced}^-(((\varepsilon_1^*)^{\frac{1}{r^*}}\mult (b^*)^{q_b^*})\gle (\varepsilon_2^*)^{\frac{1}{r^*}})), 
 \mi{atoms}(\mi{reduced}^+(((\varepsilon_1^*)^{\frac{1}{r^*}}\mult (b^*)^{q_b^*})\gle (\varepsilon_2^*)^{\frac{1}{r^*}}))\cup 
 \mi{tcons}(\mi{reduced}^+(((\varepsilon_1^*)^{\frac{1}{r^*}}\mult (b^*)^{q_b^*})\gle (\varepsilon_2^*)^{\frac{1}{r^*}}))\cup                                                              \linebreak[4]
 \mi{qatoms}(\mi{reduced}^+(((\varepsilon_1^*)^{\frac{1}{r^*}}\mult (b^*)^{q_b^*})\gle (\varepsilon_2^*)^{\frac{1}{r^*}}))\subseteq 
 {\mc A}^\gu=\mi{atoms}(\mbb{S})\cup \{\gu\}\cup (\mi{tcons}(\mbb{S})\cap \overline{C}_{\mc L})\cup \mi{qatoms}(\mbb{S})$,
$\mi{tcons}(\mi{reduced}^-(((\varepsilon_1^*)^{\frac{1}{r^*}}\mult (b^*)^{q_b^*})\gle (\varepsilon_2^*)^{\frac{1}{r^*}}))\subseteq \overline{C}_{\mc L}$,
$\mi{tcons}(\mi{reduced}^+(((\varepsilon_1^*)^{\frac{1}{r^*}}\mult (b^*)^{q_b^*})\gle (\varepsilon_2^*)^{\frac{1}{r^*}}))\subseteq \{\gu\}\cup \overline{C}_{\mc L}$,
$\mi{tcons}(\mi{reduced}^-(((\varepsilon_1^*)^{\frac{1}{r^*}}\mult (b^*)^{q_b^*})\gle (\varepsilon_2^*)^{\frac{1}{r^*}}))\cap
 \mi{tcons}(\mi{reduced}^+(((\varepsilon_1^*)^{\frac{1}{r^*}}\mult (b^*)^{q_b^*})\gle (\varepsilon_2^*)^{\frac{1}{r^*}}))=
 (\mi{tcons}(\mi{reduced}^-(((\varepsilon_1^*)^{\frac{1}{r^*}}\mult (b^*)^{q_b^*})\gle (\varepsilon_2^*)^{\frac{1}{r^*}}))\cap \overline{C}_{\mc L})\cap 
 (\mi{tcons}(\mi{reduced}^+(((\varepsilon_1^*)^{\frac{1}{r^*}}\mult (b^*)^{q_b^*})\gle (\varepsilon_2^*)^{\frac{1}{r^*}}))\cap (\{\gu\}\cup \overline{C}_{\mc L}))=
 (\mi{tcons}(\mi{reduced}^-(((\varepsilon_1^*)^{\frac{1}{r^*}}\mult (b^*)^{q_b^*})\gle (\varepsilon_2^*)^{\frac{1}{r^*}}))\cap \overline{C}_{\mc L})\cap 
 (\mi{tcons}(\mi{reduced}^+(((\varepsilon_1^*)^{\frac{1}{r^*}}\mult (b^*)^{q_b^*})\gle (\varepsilon_2^*)^{\frac{1}{r^*}}))\cap \overline{C}_{\mc L})$,
$(\mi{atoms}(\mi{reduced}^-(((\varepsilon_1^*)^{\frac{1}{r^*}}\mult (b^*)^{q_b^*})\gle (\varepsilon_2^*)^{\frac{1}{r^*}}))\cup 
  \mi{tcons}(\mi{reduced}^-(((\varepsilon_1^*)^{\frac{1}{r^*}}\mult (b^*)^{q_b^*})\gle (\varepsilon_2^*)^{\frac{1}{r^*}}))\cup 
  \mi{qatoms}(\mi{reduced}^-(((\varepsilon_1^*)^{\frac{1}{r^*}}\mult (b^*)^{q_b^*})\gle (\varepsilon_2^*)^{\frac{1}{r^*}})))\cap
 (\mi{atoms}(\mi{reduced}^+(((\varepsilon_1^*)^{\frac{1}{r^*}}\mult (b^*)^{q_b^*})\gle (\varepsilon_2^*)^{\frac{1}{r^*}}))\cup 
  \mi{tcons}(\mi{reduced}^+(((\varepsilon_1^*)^{\frac{1}{r^*}}\mult (b^*)^{q_b^*})\gle (\varepsilon_2^*)^{\frac{1}{r^*}}))\cup 
  \mi{qatoms}(\mi{reduced}^+(((\varepsilon_1^*)^{\frac{1}{r^*}}\mult (b^*)^{q_b^*})\gle (\varepsilon_2^*)^{\frac{1}{r^*}})))=
 (\mi{atoms}(\mi{reduced}^-(((\varepsilon_1^*)^{\frac{1}{r^*}}\mult (b^*)^{q_b^*})\gle (\varepsilon_2^*)^{\frac{1}{r^*}}))\cup 
  (\mi{tcons}(\mi{reduced}^-(                                                                                                                                                              \linebreak[4]
                             ((\varepsilon_1^*)^{\frac{1}{r^*}}\mult (b^*)^{q_b^*})\gle (\varepsilon_2^*)^{\frac{1}{r^*}})\cap \overline{C}_{\mc L})\cup 
  \mi{qatoms}(\mi{reduced}^-(((\varepsilon_1^*)^{\frac{1}{r^*}}\mult (b^*)^{q_b^*})\gle (\varepsilon_2^*)^{\frac{1}{r^*}})))\cap
 (\mi{atoms}(\mi{reduced}^+(((\varepsilon_1^*)^{\frac{1}{r^*}}\mult (b^*)^{q_b^*})\gle (\varepsilon_2^*)^{\frac{1}{r^*}}))\cup 
  (\mi{tcons}(\mi{reduced}^+(((\varepsilon_1^*)^{\frac{1}{r^*}}\mult (b^*)^{q_b^*})\gle (\varepsilon_2^*)^{\frac{1}{r^*}})\cap \overline{C}_{\mc L})\cup 
  \mi{qatoms}(\mi{reduced}^+(((\varepsilon_1^*)^{\frac{1}{r^*}}\mult (b^*)^{q_b^*})\gle (\varepsilon_2^*)^{\frac{1}{r^*}})))\overset{\text{(\ref{eq7gg})}}{=\!\!=} \emptyset$,
either $\{\mi{reduced}^-(((\varepsilon_1^*)^{\frac{1}{r^*}}\mult (b^*)^{q_b^*})\gle (\varepsilon_2^*)^{\frac{1}{r^*}}),\mi{reduced}^+(((\varepsilon_1^*)^{\frac{1}{r^*}}\mult (b^*)^{q_b^*})\gle (\varepsilon_2^*)^{\frac{1}{r^*}})\}\subseteq \mi{GConj}_{\mi{tcons}(S)\cap \overline{C}_{\mc L}}^{\mc L}$
or $\{\mi{reduced}^-(((\varepsilon_1^*)^{\frac{1}{r^*}}\mult (b^*)^{q_b^*})\gle (\varepsilon_2^*)^{\frac{1}{r^*}}),\mi{reduced}^+(((\varepsilon_1^*)^{\frac{1}{r^*}}\mult (b^*)^{q_b^*})\gle (\varepsilon_2^*)^{\frac{1}{r^*}})\}\not\subseteq \mi{GConj}_{\mi{tcons}(S)\cap \overline{C}_{\mc L}}^{\mc L}$;
either $\{\mi{reduced}^-(((\varepsilon_1^*)^{\frac{1}{r^*}}\mult (b^*)^{q_b^*})\gle (\varepsilon_2^*)^{\frac{1}{r^*}}),\mi{reduced}^+(((\varepsilon_1^*)^{\frac{1}{r^*}}\mult (b^*)^{q_b^*})\gle (\varepsilon_2^*)^{\frac{1}{r^*}})\}\subseteq \mi{GConj}_{\mi{tcons}(S)\cap \overline{C}_{\mc L}}^{\mc L}$;
by (\ref{eq8l}a) for $\mi{reduced}^+(((\varepsilon_1^*)^{\frac{1}{r^*}}\mult (b^*)^{q_b^*})\gle (\varepsilon_2^*)^{\frac{1}{r^*}})$ and $\mi{reduced}^-(((\varepsilon_1^*)^{\frac{1}{r^*}}\mult (b^*)^{q_b^*})\gle (\varepsilon_2^*)^{\frac{1}{r^*}})$,
either $\mi{reduced}^+(((\varepsilon_1^*)^{\frac{1}{r^*}}\mult (b^*)^{q_b^*})\gle (\varepsilon_2^*)^{\frac{1}{r^*}})\gle \mi{reduced}^-(((\varepsilon_1^*)^{\frac{1}{r^*}}\mult (b^*)^{q_b^*})\gle (\varepsilon_2^*)^{\frac{1}{r^*}})\in \mbb{S}$ 
or $\mi{reduced}^+(((\varepsilon_1^*)^{\frac{1}{r^*}}\mult (b^*)^{q_b^*})\gle (\varepsilon_2^*)^{\frac{1}{r^*}})\geql \mi{reduced}^-(((\varepsilon_1^*)^{\frac{1}{r^*}}\mult (b^*)^{q_b^*})\gle (\varepsilon_2^*)^{\frac{1}{r^*}})\in \mbb{S}$
or $\mi{reduced}^-(((\varepsilon_1^*)^{\frac{1}{r^*}}\mult (b^*)^{q_b^*})\gle (\varepsilon_2^*)^{\frac{1}{r^*}})\gle \mi{reduced}^+(((\varepsilon_1^*)^{\frac{1}{r^*}}\mult (b^*)^{q_b^*})\gle (\varepsilon_2^*)^{\frac{1}{r^*}})\in \mbb{S}$;
either ${\mf A}^*\models \mi{reduced}^+(((\varepsilon_1^*)^{\frac{1}{r^*}}\mult (b^*)^{q_b^*})\gle (\varepsilon_2^*)^{\frac{1}{r^*}})\gle
                         \mi{reduced}^-(((\varepsilon_1^*)^{\frac{1}{r^*}}\mult (b^*)^{q_b^*})\gle (\varepsilon_2^*)^{\frac{1}{r^*}})\in \mbb{S}$,
$\|\mi{reduced}^+(((\varepsilon_1^*)^{\frac{1}{r^*}}\mult (b^*)^{q_b^*})\gle (\varepsilon_2^*)^{\frac{1}{r^*}})\gle
   \mi{reduced}^-(((\varepsilon_1^*)^{\frac{1}{r^*}}\mult (b^*)^{q_b^*})\gle (\varepsilon_2^*)^{\frac{1}{r^*}})\|^{{\mf A}^*}=
 \|\mi{reduced}^+(((\varepsilon_1^*)^{\frac{1}{r^*}}\mult (b^*)^{q_b^*})\gle (\varepsilon_2^*)^{\frac{1}{r^*}})\|^{{\mf A}^*}\fle
 \|\mi{reduced}^-(((\varepsilon_1^*)^{\frac{1}{r^*}}\mult (b^*)^{q_b^*})\gle (\varepsilon_2^*)^{\frac{1}{r^*}})\|^{{\mf A}^*}=1$,
$\|\mi{reduced}^+(((\varepsilon_1^*)^{\frac{1}{r^*}}\mult (b^*)^{q_b^*})\gle (\varepsilon_2^*)^{\frac{1}{r^*}})\|^{{\mf A}^*}<
 \|\mi{reduced}^-(((\varepsilon_1^*)^{\frac{1}{r^*}}\mult (b^*)^{q_b^*})\gle (\varepsilon_2^*)^{\frac{1}{r^*}})\|^{{\mf A}^*}$,
which is a contradiction with $\|\mi{reduced}^-(((\varepsilon_1^*)^{\frac{1}{r^*}}\mult (b^*)^{q_b^*})\gle (\varepsilon_2^*)^{\frac{1}{r^*}})\|^{{\mf A}^*}<
                               \|\mi{reduced}^+(((\varepsilon_1^*)^{\frac{1}{r^*}}\mult (b^*)^{q_b^*})\gle (\varepsilon_2^*)^{\frac{1}{r^*}})\|^{{\mf A}^*}$;
or ${\mf A}^*\models \mi{reduced}^+(((\varepsilon_1^*)^{\frac{1}{r^*}}\mult (b^*)^{q_b^*})\gle (\varepsilon_2^*)^{\frac{1}{r^*}})\geql
                     \mi{reduced}^-(((\varepsilon_1^*)^{\frac{1}{r^*}}\mult (b^*)^{q_b^*})\gle (\varepsilon_2^*)^{\frac{1}{r^*}})\in \mbb{S}$,
$\|\mi{reduced}^+(((\varepsilon_1^*)^{\frac{1}{r^*}}\mult (b^*)^{q_b^*})\gle (\varepsilon_2^*)^{\frac{1}{r^*}})\geql
   \mi{reduced}^-(((\varepsilon_1^*)^{\frac{1}{r^*}}\mult (b^*)^{q_b^*})\gle (\varepsilon_2^*)^{\frac{1}{r^*}})\|^{{\mf A}^*}=
 \|\mi{reduced}^+(((\varepsilon_1^*)^{\frac{1}{r^*}}\mult (b^*)^{q_b^*})\gle (\varepsilon_2^*)^{\frac{1}{r^*}})\|^{{\mf A}^*}\feql
 \|\mi{reduced}^-(((\varepsilon_1^*)^{\frac{1}{r^*}}\mult (b^*)^{q_b^*})\gle (\varepsilon_2^*)^{\frac{1}{r^*}})\|^{{\mf A}^*}=1$,
$\|\mi{reduced}^+(((\varepsilon_1^*)^{\frac{1}{r^*}}\mult (b^*)^{q_b^*})\gle (\varepsilon_2^*)^{\frac{1}{r^*}})\|^{{\mf A}^*}=
 \|\mi{reduced}^-(((\varepsilon_1^*)^{\frac{1}{r^*}}\mult (b^*)^{q_b^*})\gle (\varepsilon_2^*)^{\frac{1}{r^*}})\|^{{\mf A}^*}$,
which is a contradiction with $\|\mi{reduced}^-(((\varepsilon_1^*)^{\frac{1}{r^*}}\mult (b^*)^{q_b^*})\gle (\varepsilon_2^*)^{\frac{1}{r^*}})\|^{{\mf A}^*}<
                               \|\mi{reduced}^+(((\varepsilon_1^*)^{\frac{1}{r^*}}\mult (b^*)^{q_b^*})\gle (\varepsilon_2^*)^{\frac{1}{r^*}})\|^{{\mf A}^*}$;
or $\mi{reduced}^-(((\varepsilon_1^*)^{\frac{1}{r^*}}\mult (b^*)^{q_b^*})\gle (\varepsilon_2^*)^{\frac{1}{r^*}})\gle
    \mi{reduced}^+(((\varepsilon_1^*)^{\frac{1}{r^*}}\mult (b^*)^{q_b^*})\gle (\varepsilon_2^*)^{\frac{1}{r^*}})\in \mbb{S}$;
$\mi{reduced}^-(((\varepsilon_1^*)^{\frac{1}{r^*}}\mult (b^*)^{q_b^*})\gle (\varepsilon_2^*)^{\frac{1}{r^*}})\gle
 \mi{reduced}^+(((\varepsilon_1^*)^{\frac{1}{r^*}}\mult (b^*)^{q_b^*})\gle (\varepsilon_2^*)^{\frac{1}{r^*}})\in \mbb{S}$;
or $\{\mi{reduced}^-(((\varepsilon_1^*)^{\frac{1}{r^*}}\mult (b^*)^{q_b^*})\gle (\varepsilon_2^*)^{\frac{1}{r^*}}),\mi{reduced}^+(((\varepsilon_1^*)^{\frac{1}{r^*}}\mult (b^*)^{q_b^*})\gle (\varepsilon_2^*)^{\frac{1}{r^*}})\}\not\subseteq \mi{GConj}_{\mi{tcons}(S)\cap \overline{C}_{\mc L}}^{\mc L}$;
by (\ref{eq8l}b) for $\mi{reduced}^+(((\varepsilon_1^*)^{\frac{1}{r^*}}\mult (b^*)^{q_b^*})\gle (\varepsilon_2^*)^{\frac{1}{r^*}})$ and $\mi{reduced}^-(((\varepsilon_1^*)^{\frac{1}{r^*}}\mult (b^*)^{q_b^*})\gle (\varepsilon_2^*)^{\frac{1}{r^*}})$,
either $\mi{reduced}^+(((\varepsilon_1^*)^{\frac{1}{r^*}}\mult (b^*)^{q_b^*})\gle (\varepsilon_2^*)^{\frac{1}{r^*}})\gleq \mi{reduced}^-(((\varepsilon_1^*)^{\frac{1}{r^*}}\mult (b^*)^{q_b^*})\gle (\varepsilon_2^*)^{\frac{1}{r^*}})\in \mbb{S}$ 
or $\mi{reduced}^-(((\varepsilon_1^*)^{\frac{1}{r^*}}\mult (b^*)^{q_b^*})\gle (\varepsilon_2^*)^{\frac{1}{r^*}})\gle \mi{reduced}^+(((\varepsilon_1^*)^{\frac{1}{r^*}}\mult (b^*)^{q_b^*})\gle (\varepsilon_2^*)^{\frac{1}{r^*}})\in \mbb{S}$; 
either ${\mf A}^*\models \mi{reduced}^+(((\varepsilon_1^*)^{\frac{1}{r^*}}\mult (b^*)^{q_b^*})\gle (\varepsilon_2^*)^{\frac{1}{r^*}})\gleq
                         \mi{reduced}^-(((\varepsilon_1^*)^{\frac{1}{r^*}}\mult (b^*)^{q_b^*})\gle (\varepsilon_2^*)^{\frac{1}{r^*}})\in \mbb{S}$,
$\|\mi{reduced}^+(((\varepsilon_1^*)^{\frac{1}{r^*}}\mult (b^*)^{q_b^*})\gle (\varepsilon_2^*)^{\frac{1}{r^*}})\gleq
   \mi{reduced}^-(((\varepsilon_1^*)^{\frac{1}{r^*}}\mult (b^*)^{q_b^*})\gle (\varepsilon_2^*)^{\frac{1}{r^*}})\|^{{\mf A}^*}=
 \|\mi{reduced}^+(((\varepsilon_1^*)^{\frac{1}{r^*}}\mult (b^*)^{q_b^*})\gle (\varepsilon_2^*)^{\frac{1}{r^*}})\|^{{\mf A}^*}\fleq
 \|\mi{reduced}^-(((\varepsilon_1^*)^{\frac{1}{r^*}}\mult (b^*)^{q_b^*})\gle (\varepsilon_2^*)^{\frac{1}{r^*}})\|^{{\mf A}^*}=1$,
$\|\mi{reduced}^+(((\varepsilon_1^*)^{\frac{1}{r^*}}\mult (b^*)^{q_b^*})\gle (\varepsilon_2^*)^{\frac{1}{r^*}})\|^{{\mf A}^*}\leq
 \|\mi{reduced}^-(((\varepsilon_1^*)^{\frac{1}{r^*}}\mult (b^*)^{q_b^*})\gle (\varepsilon_2^*)^{\frac{1}{r^*}})\|^{{\mf A}^*}$,
which is a contradiction with $\|\mi{reduced}^-(((\varepsilon_1^*)^{\frac{1}{r^*}}\mult (b^*)^{q_b^*})\gle (\varepsilon_2^*)^{\frac{1}{r^*}})\|^{{\mf A}^*}<
                               \|\mi{reduced}^+(((\varepsilon_1^*)^{\frac{1}{r^*}}\mult (b^*)^{q_b^*})\gle (\varepsilon_2^*)^{\frac{1}{r^*}})\|^{{\mf A}^*}$;
or $\mi{reduced}^-(((\varepsilon_1^*)^{\frac{1}{r^*}}\mult (b^*)^{q_b^*})\gle (\varepsilon_2^*)^{\frac{1}{r^*}})\gle
    \mi{reduced}^+(((\varepsilon_1^*)^{\frac{1}{r^*}}\mult (b^*)^{q_b^*})\gle (\varepsilon_2^*)^{\frac{1}{r^*}})\in \mbb{S}$; 
$\mi{reduced}^-(((\varepsilon_1^*)^{\frac{1}{r^*}}\mult (b^*)^{q_b^*})\gle (\varepsilon_2^*)^{\frac{1}{r^*}})\gle
 \mi{reduced}^+(((\varepsilon_1^*)^{\frac{1}{r^*}}\mult (b^*)^{q_b^*})\gle (\varepsilon_2^*)^{\frac{1}{r^*}})\in \mbb{S}$;
$\mi{reduced}^-(((\varepsilon_1^*)^{\frac{1}{r^*}}\mult (b^*)^{q_b^*})\gle (\varepsilon_2^*)^{\frac{1}{r^*}})\gle
 \mi{reduced}^+(((\varepsilon_1^*)^{\frac{1}{r^*}}\mult (b^*)^{q_b^*})\gle (\varepsilon_2^*)^{\frac{1}{r^*}})\in \mbb{S}$,  
$\mi{atoms}(b^*)\cup \mi{qatoms}(b^*)\subseteq \mi{atoms}(\upsilon^*)\cup \mi{qatoms}(\upsilon^*)\subseteq \mi{dom}({\mc V}_{\alpha-1})$,
$\mi{atoms}(\mi{reduced}^-(((\varepsilon_1^*)^{\frac{1}{r^*}}\mult (b^*)^{q_b^*})\gle (\varepsilon_2^*)^{\frac{1}{r^*}}))\cup 
 \mi{qatoms}(\mi{reduced}^-(((\varepsilon_1^*)^{\frac{1}{r^*}}\mult (b^*)^{q_b^*})\gle (\varepsilon_2^*)^{\frac{1}{r^*}}))\underset{\text{(\ref{eq7a})}}{\subseteq}
 \mi{atoms}((\varepsilon_1^*)^{\frac{1}{r^*}}\mult (b^*)^{q_b^*})\cup \mi{qatoms}((\varepsilon_1^*)^{\frac{1}{r^*}}\mult (b^*)^{q_b^*})=
 \mi{atoms}(\varepsilon_1^*)\cup \mi{qatoms}(\varepsilon_1^*)\cup \mi{atoms}(b^*)\cup \mi{qatoms}(b^*)\subseteq 
 \mi{atoms}(\varepsilon_1^*)\cup \mi{qatoms}(\varepsilon_1^*)\cup \mi{atoms}(\upsilon^*)\cup \mi{qatoms}(\upsilon^*)\subseteq \mi{dom}({\mc V}_{\alpha-1})$,
$\mi{atoms}(\mi{reduced}^+(((\varepsilon_1^*)^{\frac{1}{r^*}}\mult (b^*)^{q_b^*})\gle (\varepsilon_2^*)^{\frac{1}{r^*}}))\cup 
 \mi{qatoms}(\mi{reduced}^+(((\varepsilon_1^*)^{\frac{1}{r^*}}\mult (b^*)^{q_b^*})\gle (\varepsilon_2^*)^{\frac{1}{r^*}}))\underset{\text{(\ref{eq7b})}}{\subseteq}
 \mi{atoms}((\varepsilon_2^*)^{\frac{1}{r^*}})\cup \mi{qatoms}((\varepsilon_2^*)^{\frac{1}{r^*}})=\mi{atoms}(\varepsilon_2^*)\cup \mi{qatoms}(\varepsilon_2^*)\subseteq \mi{dom}({\mc V}_{\alpha-1})$,
${\mc A}^\gu=\mi{atoms}(\mbb{S})\cup \{\gu\}\cup (\mi{tcons}(\mbb{S})\cap \overline{C}_{\mc L})\cup \mi{qatoms}(\mbb{S})\subseteq
             \mi{GAtom}_{{\mc L}\cup \tilde{\mbb{W}}^*}\cup \{\gu\}\cup \overline{C}_{\mc L}\cup \mi{GQAtom}_{{\mc L}\cup \tilde{\mbb{W}}^*}$,
$\mi{reduced}^-(((\varepsilon_1^*)^{\frac{1}{r^*}}\mult (b^*)^{q_b^*})\gle (\varepsilon_2^*)^{\frac{1}{r^*}})\gle
 \mi{reduced}^+(((\varepsilon_1^*)^{\frac{1}{r^*}}\mult (b^*)^{q_b^*})\gle (\varepsilon_2^*)^{\frac{1}{r^*}})\in \mi{GOrdLit}_{{\mc A}^\gu}^{{\mc L}\cup \tilde{\mbb{W}}^*}\subseteq
                                                                                                                 \mi{GOrdLit}_{\mi{GAtom}_{{\mc L}\cup \tilde{\mbb{W}}^*}\cup \{\gu\}\cup \overline{C}_{\mc L}\cup \mi{GQAtom}_{{\mc L}\cup \tilde{\mbb{W}}^*}}^{{\mc L}\cup \tilde{\mbb{W}}^*}$,
$\mi{reduced}^-(((\varepsilon_1^*)^{\frac{1}{r^*}}\mult (b^*)^{q_b^*})\gle (\varepsilon_2^*)^{\frac{1}{r^*}})\not\sqsubseteq 
 \mi{reduced}^+(((\varepsilon_1^*)^{\frac{1}{r^*}}\mult (b^*)^{q_b^*})\gle (\varepsilon_2^*)^{\frac{1}{r^*}})$;
$\mi{reduced}^-(((\varepsilon_1^*)^{\frac{1}{r^*}}\mult (b^*)^{q_b^*})\gle (\varepsilon_2^*)^{\frac{1}{r^*}})\gle
 \mi{reduced}^+(((\varepsilon_1^*)^{\frac{1}{r^*}}\mult (b^*)^{q_b^*})\gle (\varepsilon_2^*)^{\frac{1}{r^*}})$ is not a contradiction or a tautology;
$\{\gz\gle a \,|\, a\in \mi{atoms}(\varepsilon_1^*)\cup \mi{qatoms}(\varepsilon_1^*)\cup \mi{atoms}(\varepsilon_2^*)\cup \mi{qatoms}(\varepsilon_2^*)\}\subseteq \mbb{S}$,
$\{\gz\gle a \,|\, a\in \mi{atoms}(\mi{reduced}^-(((\varepsilon_1^*)^{\frac{1}{r^*}}\mult (b^*)^{q_b^*})\gle (\varepsilon_2^*)^{\frac{1}{r^*}}))\cup 
                        \mi{qatoms}(\mi{reduced}^-(((\varepsilon_1^*)^{\frac{1}{r^*}}\mult (b^*)^{q_b^*})\gle (\varepsilon_2^*)^{\frac{1}{r^*}}))\cup
                        \mi{atoms}(\mi{reduced}^+(((\varepsilon_1^*)^{\frac{1}{r^*}}\mult (b^*)^{q_b^*})\gle (\varepsilon_2^*)^{\frac{1}{r^*}}))\cup 
                        \mi{qatoms}(\mi{reduced}^+(((\varepsilon_1^*)^{\frac{1}{r^*}}\mult (b^*)^{q_b^*})\gle (\varepsilon_2^*)^{\frac{1}{r^*}}))\}\subseteq
 \{\gz\gle a \,|\, a\in \mi{atoms}(\varepsilon_1^*)\cup \mi{qatoms}(\varepsilon_1^*)\cup \mi{atoms}(\varepsilon_2^*)\cup \mi{qatoms}(\varepsilon_2^*)\cup \mi{atoms}(\upsilon^*)\cup \mi{qatoms}(\upsilon^*)\}\subseteq \mbb{S}$;
$\{\mi{reduced}^-(((\varepsilon_1^*)^{\frac{1}{r^*}}\mult (b^*)^{q_b^*})\gle (\varepsilon_2^*)^{\frac{1}{r^*}})\gle
   \mi{reduced}^+(((\varepsilon_1^*)^{\frac{1}{r^*}}\mult (b^*)^{q_b^*})\gle (\varepsilon_2^*)^{\frac{1}{r^*}})\}\subseteq \mbb{S}$ is guarded with respect to $\mbb{S}$;
$\mi{reduced}^-(((\varepsilon_1^*)^{\frac{1}{r^*}}\mult (b^*)^{q_b^*})\gle (\varepsilon_2^*)^{\frac{1}{r^*}})\gle
 \mi{reduced}^+(((\varepsilon_1^*)^{\frac{1}{r^*}}\mult (b^*)^{q_b^*})\gle (\varepsilon_2^*)^{\frac{1}{r^*}})\in \langle \mbb{S}\rangle$,
$\mi{reduced}^-(((\varepsilon_1^*)^{\frac{1}{r^*}}\mult (b^*)^{q_b^*})\gle (\varepsilon_2^*)^{\frac{1}{r^*}})\gle
 \mi{reduced}^+(((\varepsilon_1^*)^{\frac{1}{r^*}}\mult (b^*)^{q_b^*})\gle (\varepsilon_2^*)^{\frac{1}{r^*}})=
 \mi{reduced}(((\varepsilon_1^*)^{\frac{1}{r^*}}\mult (b^*)^{q_b^*})\gle (\varepsilon_2^*)^{\frac{1}{r^*}})\in \mi{clo}$;
by (\ref{eq8f}e) for $\alpha-1<\xi\leq \omega$, 
$\|\mi{reduced}^-(((\varepsilon_1^*)^{\frac{1}{r^*}}\mult (b^*)^{q_b^*})\gle (\varepsilon_2^*)^{\frac{1}{r^*}})\|^{{\mc V}_{\alpha-1}}<
 \|\mi{reduced}^+(((\varepsilon_1^*)^{\frac{1}{r^*}}\mult (b^*)^{q_b^*})\gle (\varepsilon_2^*)^{\frac{1}{r^*}})\|^{{\mc V}_{\alpha-1}}$;
$\|(\varepsilon_2^*)^{\frac{1}{r^*}})\|^{{\mc V}_{\alpha-1}}=\left(\|\varepsilon_2^*\|^{{\mc V}_{\alpha-1}}\right)^{\frac{1}{r^*}}\in (0,1]$,
\begin{alignat*}{1}
& \|(\varepsilon_1^*)^{\frac{1}{r^*}}\mult (b^*)^{q_b^*}\|^{{\mc V}_{\alpha-1}}=\left(\|\varepsilon_1^*\|^{{\mc V}_{\alpha-1}}\right)^{\frac{1}{r^*}}\fswedge {\mc V}_{\alpha-1}(b^*)^{q_b^*}\underset{\text{(\ref{eq7iiii})}}{<} 
  \|(\varepsilon_2^*)^{\frac{1}{r^*}}\|^{{\mc V}_{\alpha-1}}=\left(\|\varepsilon_2^*\|^{{\mc V}_{\alpha-1}}\right)^{\frac{1}{r^*}}, \\
& {\mc V}_{\alpha-1}(b^*)^{q_b^*}<\frac{\left(\|\varepsilon_2^*\|^{{\mc V}_{\alpha-1}}\right)^{\frac{1}{r^*}}}
                                       {\left(\|\varepsilon_1^*\|^{{\mc V}_{\alpha-1}}\right)^{\frac{1}{r^*}}}=\left(\frac{\|\varepsilon_2^*\|^{{\mc V}_{\alpha-1}}}
                                                                                                                          {\|\varepsilon_1^*\|^{{\mc V}_{\alpha-1}}}\right)^{\frac{1}{r^*}},
\end{alignat*}
which is a contradiction with $\left(\frac{\|\varepsilon_2^*\|^{{\mc V}_{\alpha-1}}}
                                          {\|\varepsilon_1^*\|^{{\mc V}_{\alpha-1}}}\right)^{\frac{1}{r^*}}\leq {\mc V}_{\alpha-1}(b^*)^{q_b^*}$.

Case 6:
$\mbb{E}_{\alpha-1}\neq \emptyset$.
Then ${\mc ICC}(\alpha)$ holds.

So, in both Cases 5 and 6, ${\mc ICC}(\alpha)$ holds;
for all $1\leq \alpha\leq \xi\leq \omega$ satisfying $\alpha<\omega$, ${\mc ICC}(\alpha)$ holds;
we have that there does not exist a contradiction of $\mbb{S}$;
by (ii), there exists an interpretation ${\mf M}$ of ${\mc L}\cup \tilde{\mbb{W}}$ defined by recursion in $\omega$ steps using the partial valuations ${\mc V}_\alpha$, 
$\alpha\leq \xi\leq \omega$ satisfying $\alpha<\omega$, satisfying that ${\mf M}|_{\mc L}$ is a model of $S$ of ${\mc L}$;
(iii) holds.

We proceed by contradiction.
Let $S$ be unsatisfiable; 
for all ${\mc S}\in {\mc S}\mi{el}(\{\{j \,|\, j\leq m_\iota\}_\iota \,|\, \iota<\gamma\})$, 
$\mbb{S}=\{\varepsilon_{{\mc S}(\iota)}^\iota\diamond_{{\mc S}(\iota)}^\iota \upsilon_{{\mc S}(\iota)}^\iota \,|\, \varepsilon_{{\mc S}(\iota)}^\iota, \upsilon_{{\mc S}(\iota)}^\iota\in \{\gz,\gu\}\cup \mi{GConj}_{{\mc L}\cup \tilde{\mbb{W}}},
                                                                                                                   \diamond_{{\mc S}(\iota)}^\iota\in \{\geql,\gleq,\gle\}, \iota<\gamma\}\subseteq \mi{GOrdCl}_{{\mc L}\cup \tilde{\mbb{W}}}$
without the existence of a contradiction, and
$1\leq \alpha\leq \xi\leq \omega$ satisfying $\alpha<\omega$, ${\mc ICC}(\alpha)$ hold; 
$\square\not\in \mi{clo}^{\mc H}(S)$.
Then, by Lemma \ref{le8}, there exists ${\mc S}^*\in {\mc S}\mi{el}(\{\{j \,|\, j\leq m_\iota\}_\iota \,|\, \iota<\gamma\})$ satisfying that
there does not exist a contradiction of $\mbb{S}=\{\varepsilon_{{\mc S}^*(\iota)}^\iota\diamond_{{\mc S}^*(\iota)}^\iota \upsilon_{{\mc S}^*(\iota)}^\iota \,|\, \varepsilon_{{\mc S}^*(\iota)}^\iota, \upsilon_{{\mc S}^*(\iota)}^\iota\in \{\gz,\gu\}\cup \mi{GConj}_{{\mc L}\cup \tilde{\mbb{W}}},
                                                                                                                                                                 \diamond_{{\mc S}^*(\iota)}^\iota\in \{\geql,\gleq,\gle\}, \iota<\gamma\}\subseteq \mi{GOrdCl}_{{\mc L}\cup \tilde{\mbb{W}}}$;
for all $1\leq \alpha\leq \xi\leq \omega$ satisfying $\alpha<\omega$, ${\mc ICC}(\alpha)$ holds;
by (ii), there exists an interpretation ${\mf M}$ of ${\mc L}\cup \tilde{\mbb{W}}$ satisfying that ${\mf M}|_{\mc L}$ is a model of $S$ of ${\mc L}$, which is a contradiction that $S$ is unsatisfiable;
$\square\in \mi{clo}^{\mc H}(S)$;
(iv) holds.
\qed
\end{proof}

The deduction problem of a formula from a theory can be solved as follows:

\begin{corollary}
\label{cor2}
Let ${\mc L}$ contain at least one constant symbol.
Let $n_0\in \mbb{N}$, $\phi\in \mi{Form}_{\mc L}$, $T\subseteq \mi{Form}_{\mc L}$.
There exist $J_T^\phi\subseteq \{(i,j) \,|\, i\geq n_0, j\in \mbb{N}\}\subseteq \mbb{I}$ and
$S_T^\phi\subseteq \mi{OrdCl}_{{\mc L}\cup \{\tilde{p}_\mbbm{j} \,|\, \mbbm{j}\in J_T^\phi\}}$ such that
if, for all ${\mc S}\in {\mc S}\mi{el}(\{\{j \,|\, j\leq m_\iota\}_\iota \,|\, \iota<\gamma\})$, 
$\mbb{S}=\{\varepsilon_{{\mc S}(\iota)}^\iota\diamond_{{\mc S}(\iota)}^\iota \upsilon_{{\mc S}(\iota)}^\iota \,|\, \varepsilon_{{\mc S}(\iota)}^\iota, \upsilon_{{\mc S}(\iota)}^\iota\in \{\gz,\gu\}\cup \mi{GConj}_{{\mc L}\cup \{\tilde{p}_\mbbm{j} \,|\, \mbbm{j}\in J_T^\phi\}\cup \tilde{\mbb{W}}},
                                                                                                                   \diamond_{{\mc S}(\iota)}^\iota\in \{\geql,\gleq,\gle\}, \iota<\gamma\}\subseteq \mi{GOrdCl}_{{\mc L}\cup \{\tilde{p}_\mbbm{j} \,|\, \mbbm{j}\in J_T^\phi\}\cup \tilde{\mbb{W}}}$
without the existence of a contradiction, and
$1\leq \alpha\leq \xi\leq \omega$ such that $\alpha<\omega$, ${\mc ICC}(\alpha)$ holds,
then $T\models \phi$ if and only if $\square\in \mi{clo}^{\mc H}(S_T^\phi)$.
\end{corollary}

\begin{proof}
We get by Theorem \ref{T1}(ii) that there exist 
$J_T^\phi\subseteq \{(i,j) \,|\, i\geq n_0, j\in \mbb{N}\}\subseteq \mbb{I}$ and
$S_T^\phi\subseteq \mi{OrdCl}_{{\mc L}\cup \{\tilde{p}_\mbbm{j} \,|\, \mbbm{j}\in J_T^\phi\}}$ satisfying that 
$T\models \phi$ if and only if $S_T^\phi$ is unsatisfiable;
we have that ${\mc L}$ is countable, and $\tilde{\mbb{W}}$ and $\mbb{I}$ are countably infinite;
$\tilde{\mbb{W}}\cap (\mi{Func}_{{\mc L}\cup \{\tilde{p}_\mbbm{j} \,|\, \mbbm{j}\in J_T^\phi\}}\cup \{\tilde{f}_0\})=\tilde{\mbb{W}}\cap (\mi{Func}_{\mc L}\cup \{\tilde{f}_0\})=\emptyset$;
$J_T^\phi\subseteq \mbb{I}$, $\{\tilde{p}_\mbbm{j} \,|\, \mbbm{j}\in J_T^\phi\}$, ${\mc L}\cup \{\tilde{p}_\mbbm{j} \,|\, \mbbm{j}\in J_T^\phi\}$,
$\mi{GOrdCl}_{{\mc L}\cup \{\tilde{p}_\mbbm{j} \,|\, \mbbm{j}\in J_T^\phi\}\cup \tilde{\mbb{W}}}$ are countable;
$\emptyset\neq \mi{clo}^{\mc H}(S_T^\phi)\subseteq \mi{GOrdCl}_{{\mc L}\cup \{\tilde{p}_\mbbm{j} \,|\, \mbbm{j}\in J_T^\phi\}\cup \tilde{\mbb{W}}}$ is countable;
there exists $1\leq \gamma\leq \omega$ satisfying
$\mi{clo}^{\mc H}(S_T^\phi)=\{\bigvee_{j=0}^{m_\iota} \varepsilon_j^\iota\diamond_j^\iota \upsilon_j^\iota \,|\, \varepsilon_j^\iota, \upsilon_j^\iota\in \{\gz,\gu\}\cup \mi{GConj}_{{\mc L}\cup \{\tilde{p}_\mbbm{j} \,|\, \mbbm{j}\in J_T^\phi\}\cup \tilde{\mbb{W}}},
                                                                                                                 \diamond_j^\iota\in \{\geql,\gleq,\gle\}, \iota<\gamma\}\subseteq \mi{GOrdCl}_{{\mc L}\cup \{\tilde{p}_\mbbm{j} \,|\, \mbbm{j}\in J_T^\phi\}\cup \tilde{\mbb{W}}}$;
we have that ${\mc L}$ contains at least one constant symbol;
an expansion ${\mc L}\cup \{\tilde{p}_\mbbm{j} \,|\, \mbbm{j}\in J_T^\phi\}$ of ${\mc L}$ contains at least one constant symbol;
by Theorem \ref{T3}(i,iv) for ${\mc L}={\mc L}\cup \{\tilde{p}_\mbbm{j} \,|\, \mbbm{j}\in J_T^\phi\}$ and $S=S_T^\phi$,
if, for all ${\mc S}\in {\mc S}\mi{el}(\{\{j \,|\, j\leq m_\iota\}_\iota \,|\, \iota<\gamma\})$, 
$\mbb{S}=\{\varepsilon_{{\mc S}(\iota)}^\iota\diamond_{{\mc S}(\iota)}^\iota \upsilon_{{\mc S}(\iota)}^\iota \,|\, \varepsilon_{{\mc S}(\iota)}^\iota, \upsilon_{{\mc S}(\iota)}^\iota\in \{\gz,\gu\}\cup \mi{GConj}_{{\mc L}\cup \{\tilde{p}_\mbbm{j} \,|\, \mbbm{j}\in J_T^\phi\}\cup \tilde{\mbb{W}}},
                                                                                                                   \diamond_{{\mc S}(\iota)}^\iota\in \{\geql,\gleq,\gle\}, \iota<\gamma\}\subseteq \mi{GOrdCl}_{{\mc L}\cup \{\tilde{p}_\mbbm{j} \,|\, \mbbm{j}\in J_T^\phi\}\cup \tilde{\mbb{W}}}$
without the existence of a contradiction, and
$1\leq \alpha\leq \xi\leq \omega$ satisfying that $\alpha<\omega$, ${\mc ICC}(\alpha)$ holds,
if $\square\in \mi{clo}^{\mc H}(S_T^\phi)$, $S_T^\phi$ is unsatisfiable;
if $S_T^\phi$ is unsatisfiable, $\square\in \mi{clo}^{\mc H}(S_T^\phi)$;
$T\models \phi$ if and only if $\square\in \mi{clo}^{\mc H}(S_T^\phi)$.
\qed
\end{proof}

Consider the following clausal theory $S=\{\gz\gle p_1,p_1\gle \gu,\gz\gle p_2,p_2\gle \gu,p_1\gle p_2,\gz\gle q_1,q_2\gle \gu\}\cup \{q_1\gle p_1^n\vee p_2^{\frac{1}{n}}\gle q_2 \,|\, n\geq 1\}$ of ${\mc L}$,
where $p_1$, $p_2$, $q_1$, $q_2$ are nullary predicate symbols of ${\mc L}$.
Let ${\mf M}$ be an interpretation of ${\mc L}$ such that ${\mf M}\models \{\gz\gle p_1,p_1\gle \gu,\gz\gle p_2,p_2\gle \gu,p_1\gle p_2,\gz\gle q_1,q_2\gle \gu\}$. 
Then $0<\|p_1\|^{\mf M}<\|p_2\|^{\mf M}<1$, $0<\|q_1\|^{\mf M}$, $\|q_2\|^{\mf M}<1$.
However, $\lim_{n\rightarrow \infty} \|p_1^n\|^{\mf M}=\lim_{n\rightarrow \infty} \left(\|p_1\|^{\mf M}\right)^n=0$, 
$\lim_{n\rightarrow \infty} \|p_2^{\frac{1}{n}}\|^{\mf M}=\lim_{n\rightarrow \infty} \left(\|p_2\|^{\mf M}\right)^{\frac{1}{n}}=1$,
${\mf M}\not\models \{q_1\gle p_1^n\vee p_2^{\frac{1}{n}}\gle q_2 \,|\, n\geq 1\}\subseteq S$.
So, $S$ is unsatisfiable.
We have that $\emptyset\neq \mi{clo}^{\mc H}(S)$ is countable, and
there exists $1\leq \gamma\leq \omega$ satisfying
$\mi{clo}^{\mc H}(S)=\{\bigvee_{j=0}^{m_\iota} \varepsilon_j^\iota\diamond_j^\iota \upsilon_j^\iota \,|\, \varepsilon_j^\iota, \upsilon_j^\iota\in \{\gz,\gu\}\cup \mi{GConj}_{{\mc L}\cup \tilde{\mbb{W}}},
                                                                                                          \diamond_j^\iota\in \{\geql,\gleq,\gle\}, \iota<\gamma\}$.
It is a simple matter to see that $\square\not\in \mi{clo}^{\mc H}(S)$; Rule \cref{ceq4hr0} does not produce $\square$, 
because it is correct and every finite subset of $\mi{clo}^{\mc H}(S)$ is satisfiable.
For all ${\mc S}\in {\mc S}\mi{el}(\{\{j \,|\, j\leq m_\iota\}_\iota \,|\, \iota<\gamma\})$ and $n\geq 1$,
$\mbb{S}=\{\varepsilon_{{\mc S}(\iota)}^\iota\diamond_{{\mc S}(\iota)}^\iota \upsilon_{{\mc S}(\iota)}^\iota \,|\, \varepsilon_{{\mc S}(\iota)}^\iota, \upsilon_{{\mc S}(\iota)}^\iota\in \{\gz,\gu\}\cup \mi{GConj}_{{\mc L}\cup \tilde{\mbb{W}}},
                                                                                                                   \diamond_{{\mc S}(\iota)}^\iota\in \{\geql,\gleq,\gle\}, \iota<\gamma\}$
contains either $q_1\gle p_1^n$ or $p_2^{\frac{1}{n}}\gle q_2$;
$\xi=\mi{card}(\{p_1,p_2,q_1,q_2\})=4$, and ${\mc ICC}(3)$ or ${\mc ICC}(4)$ does not hold.                                                                                                     
Note that ${\mc S}\mi{el}(\{\{j \,|\, j\leq m_\iota\}_\iota \,|\, \iota<\gamma\})$ is uncountable, and
we have uncountably many contradiction-free branches $\mbb{S}$ for which ${\mc ICC}(4)$ does not hold.

\subsection{An example of refutation}
\label{S4.3}

We illustrate the calculus with a small deduction problem which involves quantifiers, a power, and truth constants.
Let ${\mc L}$ contain a constant symbol, unary predicate symbols $p$, $q$, and let $\frac{1}{4}, \frac{1}{2}\in C_{\mc L}$.
We consider 
\begin{equation*}
T=\big\{\forall x\, (p(x)\rightarrow q(x)\swedge q(x)),\ \overline{\tfrac{1}{4}}\gle \exists x\, p(x)\big\}, \qquad
\phi=\overline{\tfrac{1}{2}}\gle \exists x\, q(x).
\end{equation*}
Then $T\models \phi$: 
in a model of $T$, there is an element $u$ of the universum at which the truth value of $p$ is greater than $\frac{1}{4}$, hence, the truth value of $q$ at $u$ is greater than $\frac{1}{2}$.
For the sake of brevity, we do not follow the translation from Theorem \ref{T1}, which introduces fresh atoms, and directly use the order clausal theory
\begin{equation*}
S=\big\{p(x)\gleq q(x)^2,\ \overline{\tfrac{1}{4}}\gle \exists x\, p(x),\ \exists x\, q(x)\gleq \overline{\tfrac{1}{2}}\big\}.
\end{equation*}
An interpretation is a model of $S$ if and only if it is a model of $T$ and not a model of $\phi$; 
therefore, $T\models \phi$ if and only if $S$ is unsatisfiable.
Let $\tilde{w}\in \tilde{\mbb{W}}$ denote the fresh constant symbol introduced in Step 4.
A refutation of $S$ is as follows:
\begin{equation*}
\begin{array}{r@{\quad}l@{\qquad}l}
 1  & \overline{\frac{1}{4}}\gle \exists x\, p(x)                                                      & \text{\it instance of}\ S \\[1.5mm]
 2  & \exists x\, q(x)\gleq \overline{\frac{1}{2}}                                                     & \text{\it instance of}\ S \\[1.5mm]
 3  & \big(\overline{\frac{1}{2}}\big)^2\geql \overline{\frac{1}{4}}                                   & \in \mi{ordtcons}(S) \\[1.5mm]
 4  & \exists x\, p(x)\gleq \overline{\frac{1}{4}}\vee \overline{\frac{1}{4}}\gle p(\tilde{w})         & \text{\it Rule}\ (\cref{ceq4hr4})\ \text{\it for}\ \exists x\, p(x), \overline{\frac{1}{4}} \\[1.5mm]
 5  & p(\tilde{w})\gleq q(\tilde{w})^2                                                                 & \text{\it instance of}\ S \\[1.5mm]
 6  & q(\tilde{w})\gleq \exists x\, q(x)                                                               & \text{\it Rule}\ (\cref{ceq4hr2})\ \text{\it for}\ \exists x\, q(x) \\[1.5mm]
 7  & \exists x\, p(x)\geql \gz\vee \gz\gle \exists x\, p(x)                                           & \text{\it Rule}\ (\cref{ceq4hr00}) \\[1.5mm]
 8  & p(\tilde{w})\geql \gz\vee \gz\gle p(\tilde{w})                                                   & \text{\it Rule}\ (\cref{ceq4hr00}) \\[1.5mm]
 9  & q(\tilde{w})\geql \gz\vee \gz\gle q(\tilde{w})                                                   & \text{\it Rule}\ (\cref{ceq4hr00}) \\[1.5mm]
10  & \exists x\, q(x)\geql \gz\vee \gz\gle \exists x\, q(x)                                           & \text{\it Rule}\ (\cref{ceq4hr00}) \\[1.5mm]
11  & \exists x\, p(x)\geql \gz\vee \overline{\frac{1}{4}}\gle p(\tilde{w})                            & \text{\it Rule}\ (\cref{ceq4hr0})\ \text{\it for}\ 1, 4, 7 \\[1.5mm]
12  & \overline{\frac{1}{4}}\gle p(\tilde{w})                                                          & \text{\it Rule}\ (\cref{ceq4hr0})\ \text{\it for}\ 1, 11 \\[1.5mm]
13  & \gz\gle p(\tilde{w})                                                                             & \text{\it Rule}\ (\cref{ceq4hr0})\ \text{\it for}\ 8, 12 \\[1.5mm]
14  & \gz\gle q(\tilde{w})                                                                             & \text{\it Rule}\ (\cref{ceq4hr0})\ \text{\it for}\ 5, 9, 13 \\[1.5mm]
15  & \gz\gle \exists x\, q(x)                                                                         & \text{\it Rule}\ (\cref{ceq4hr0})\ \text{\it for}\ 6, 10, 14 \\[1.5mm]
16  & \square                                                                                          & \text{\it Rule}\ (\cref{ceq4hr0})\ \text{\it for}\ 2, 3, 5, 6, 12, 13, 14, 15
\end{array}
\end{equation*}
In Step 11, the order literals $\overline{\frac{1}{4}}\gle \exists x\, p(x)$ and $\exists x\, p(x)\gleq \overline{\frac{1}{4}}$ are contradictory under the guard $\gz\gle \exists x\, p(x)$.
Steps 12--15 discard the cases that some of the atoms and quantified atoms in question is equal to $\gz$.
The last step is based on the product of powers
\begin{alignat*}{1}
& \big(\overline{\tfrac{1}{4}}\gle p(\tilde{w})\big)\mult \big(p(\tilde{w})\gleq q(\tilde{w})^2\big)\mult \big(q(\tilde{w})\gleq \exists x\, q(x)\big)^2\mult 
  \big(\exists x\, q(x)\gleq \overline{\tfrac{1}{2}}\big)^2\mult \big(\big(\overline{\tfrac{1}{2}}\big)^2\geql \overline{\tfrac{1}{4}}\big)= \\
& \quad \Cn\gle \Cn, \qquad 
  \Cn=\overline{\tfrac{1}{4}}\swedge \big(\overline{\tfrac{1}{2}}\big)^2\swedge p(\tilde{w})\swedge q(\tilde{w})^2\swedge (\exists x\, q(x))^2,
\end{alignat*}
which is a contradiction; the guards of $p(\tilde{w})$, $q(\tilde{w})$, and $\exists x\, q(x)$ are supplied by Steps 13--15.

\section{Related work}
\label{S5}

{\it Proof calculi for Product logic.}
Metcalfe, Olivetti, and Gabbay \cite{MEOLGA04} have proposed analytic calculi for propositional Product logic, among others hypersequent and labelled ones.
Another line of research reduces satisfiability and validity in propositional fuzzy logics to mixed integer programming \cite{Hah94a,Hah97b} or 
to satisfiability modulo theories \cite{ANBOMAVI12,ANBOMAVI16}.
These approaches are aimed at the propositional level, where the number of atoms in question is finite.
Our calculus works directly with first-order order clauses; 
the arithmetic part of inference is restricted to testing whether there exists a contradictory product of powers of given order literals.
In the propositional case, the test can be formulated via a homogeneous system of linear equations, cf. \cite{Guller2024a}.

{\it Resolution in fuzzy logics.}
In G\"{o}del logic, Baaz and Ferm\"{u}ller \cite{BAFE10} have introduced a resolution mechanism for the prenex fragment, and 
Baaz, Ciabattoni, and Ferm\"{u}ller \cite{BACIFE12} have dealt with theorem proving for prenex formulae with $\del$.
We do not assume prenex form, since quantified atoms are admitted in order clauses.
Our calculus is closest to the hyperresolution calculus for G\"{o}del logic with truth constants \cite{Guller2019b}, whose basic scheme we follow: 
translation with fresh atoms, order clauses, and witnessing rules.
Treating transitive relations by dedicated inference rules instead of axioms also resembles ordered chaining calculi \cite{BAGA98}; 
in our case, chaining is replaced with multiplication and cancellation.

{\it Real-valued logics with explicit sets of truth values.}
In the signed logic paradigm \cite{Hah94b,BEHAMA00}, formulae are labelled with sets of truth values.
Fagin, Riegel, and Gray \cite{FARIGR22} have generalised this idea to multi-dimensional sentences, which restrict the tuples of truth values of several formulae at once, and 
Badia, Fagin, and Noguera \cite{BAFANO23} have extended the framework to the first-order case.
In our approach, truth values enter the language only by means of truth constants, and relations among formulae are expressed by the connectives $\geql$, $\gleq$, and $\gle$.

{\it Completeness with respect to the standard semantics.}
Savick\'{y} et al. \cite{SACIESGONO06} have proved canonical standard completeness of propositional Product logic with truth constants, and 
have shown that its strong version, for deduction from arbitrary theories, fails.
For the first-order case, see \cite{ESGONO09}.
Strong standard completeness can be restored by infinitary means, cf. \cite{Mon06,VIBOESGO17}.
Our calculus remains finitary: every deduction is finite, and the infinitary aspect is moved to the condition ${\mc ICC}$.
In view of \cite{Mon01}, some condition of this kind is unavoidable.

\section{Conclusions}
\label{S6}

In the paper, we have generalised the hyperresolution principle to first-order Product logic with intermediate truth constants and the connectives $\geql$, $\gleq$, $\gle$, $\del$.
A formula and a countable theory are translated to an order clausal theory whose unsatisfiability is equivalent to the deduction problem in question.
Order clauses compare conjunctions of rational powers of atoms, truth constants, and quantified atoms, and 
the central hyperresolution rule looks for a contradictory product of powers of order literals.
We have proved that the calculus is refutation sound, and refutation complete under the infinitary consistency condition ${\mc ICC}$ with respect to the canonical standard semantics.
The condition cannot simply be omitted: the standard semantics is not compact, and the standard tautologies of first-order Product logic are not recursively enumerable \cite{Mon01}.

The condition ${\mc ICC}$ refers to the whole closure of an order clausal theory and to a model construction, so it is not effective in general.
A natural question is which syntactic restrictions guarantee it.
Candidates are classes of theories where only finitely many bounds on every atom may arise.
For such classes, the calculus would provide a semi-decision procedure for the deduction problem.
From the practical point of view, the order dichotomy and witnessing rules are highly non-deterministic, and refinements restricting their application are desirable.

Another direction of our future work is multi-step fuzzy inference.
In \cite{Guller2025}, reachability, stability, and the existence of a $k$-cycle in inference with the Mamdani-Assilian type of fuzzy rules have been expressed as deduction problems in G\"{o}del logic.
Product logic with truth constants is a suitable framework for the variant of this inference which exploits the product $t$-norm, Larsen's method \cite{Lar80}.
We would like to investigate whether the corresponding theories fall into a class satisfying ${\mc ICC}$.

\bibliographystyle{elsarticle-num}
\bibliography{fsssub26}

@inproceedings{ANBOMAVI12,
  title={Building automated theorem provers for infinitely-valued logics with satisfiability modulo theory solvers},
  author={Ans{\'o}tegui, Carlos and Bofill, Miquel and Many{\`a}, Felip and Villaret, Mateu},
  booktitle={2012 IEEE 42nd International Symposium on Multiple-Valued Logic},
  pages={25--30},
  year={2012},
  organization={IEEE}
}

@article{ANBOMAVI16,
  title={Automated theorem provers for multiple-valued logics with satisfiability modulo theory solvers},
  author={Ans{\'o}tegui, Carlos and Bofill, Miquel and Many{\`a}, Felip and Villaret, Mateu},
  journal={Fuzzy Sets and Systems},
  volume={292},
  pages={32--48},
  year={2016},
  publisher={Elsevier}
}

@article{BACIFE12,
  author    = {Matthias Baaz and
               Agata Ciabattoni and
               Christian G. Ferm{\"{u}}ller},
  title     = {Theorem proving for prenex {G}{\"{o}}del logic with {D}elta: checking
               validity and unsatisfiability},
  journal   = {Logical Methods in Computer Science},
  volume    = {8},
  number    = {1:20},
  year      = {2012},
  pages     = {1-23},
  urlx       = {https://doi.org/10.2168/LMCS-8(1:20)2012},
  doix       = {10.2168/LMCS-8(1:20)2012},
  bibsource = {dblp computer science bibliography, https://dblp.org}
}

@inproceedings{BAFE10,
  author    = {Matthias Baaz and
               Christian G. Ferm{\"u}ller},
  title     = {A Resolution Mechanism for Prenex {G}{\"{o}}del Logic},
  year      = {2010},
  pages     = {67-79},
  ee        = {http://dx.doi.org/10.1007/978-3-642-15205-4\_9},
  editor    = {Anuj Dawar and
               Helmut Veith},
  booktitle = {Computer Science Logic, 24th International Workshop, CSL
               2010, 19th Annual Conference of the EACSL, Brno, Czech Republic,
               August 23-27, 2010, Proceedings},
  publisher = {Springer},
  series    = {Lecture Notes in Computer Science},
  volume    = {6247},
  isbn      = {978-3-642-15204-7},
  ee        = {http://dx.doi.org/10.1007/978-3-642-15205-4},
  bibsource = {DBLP, http://dblp.uni-trier.de}
}

@misc{BAFANO23,
  title={New foundations of reasoning via real-valued first-order logics},
  author={Guillermo Badia and Ronald Fagin and Carles Noguera},
  note={arXiv:2207.00086},
  DOI={10.48550/arXiv.2207.00086},
  url={https://arxiv.org/abs/2207.00086},
  year={2023},
  month={Feb}
}

@article{BAGA98,
  author    = {Leo Bachmair and
               Harald Ganzinger},
  title     = {Ordered Chaining Calculi for First-Order Theories of Transitive
               Relations},
  journal   = {J. ACM},
  volume    = {45},
  number    = {6},
  year      = {1998},
  pages     = {1007-1049},
  ee        = {http://doi.acm.org/10.1145/293347.293352},
  bibsource = {DBLP, http://dblp.uni-trier.de}
}

@incollection{Baa96,
  author    = {Baaz, Matthias},
  title     = {Infinite-Valued {G}{\"o}del Logics with 0-1-Projections and Relativizations},
  booktitle = {G{\"o}del '96: Logical Foundations of Mathematics, Computer Science and Physics---Kurt G{\"o}del's Legacy},
  editor    = {H{\'a}jek, Petr},
  series    = {Lecture Notes in Logic},
  volume    = {6},
  pages     = {23--33},
  publisher = {Springer},
  year      = {1996},
  doi       = {10.1007/978-3-662-21963-8_2}
}

@incollection{BEHAMA00,
year={2000},
isbn={978-94-010-5781-3},
booktitle={Labelled Deduction},
volume={17},
series={Applied Logic Series},
editor={Basin, David and D’Agostino, Marcello and Gabbay, DovM. and Matthews, Se\'an and Vigan\`o, Luca},
doix={10.1007/978-94-011-4040-9_3},
title={The {SAT} Problem of Signed {CNF} Formulas},
urlx={http://dx.doi.org/10.1007/978-94-011-4040-9\_3},
publisher={Springer Netherlands},
author={Beckert, Bernhard and H\"ahnle, Reiner and Many\`a, Felip},
pages={59--80},
languagex={English}
}

@article{Boy92,
  author    = {Thierry Boy de la Tour},
  title     = {An Optimality Result for Clause Form Translation},
  journal   = {J. Symb. Comput.},
  volume    = {14},
  number    = {4},
  year      = {1992},
  pages     = {283-302},
  bibsource = {DBLP, http://dblp.uni-trier.de}
}

@article{CITO00,
  title={An algebraic analysis of product logic},
  author={Cignoli, Roberto and Torrens, Antoni},
  journal={Multiple Valued Logic},
  volume={5},
  number={45-65},
  pages={77--78},
  year={2000}
}

@article{CIESGIGOMONO09,
  author  = {Cintula, P. and Esteva, F. and Gispert, J. and Godo, L. and Montagna, F. and Noguera, C.},
  title   = {Distinguished Algebraic Semantics for T-Norm Based Fuzzy Logics},
  journal = {Annals of Pure and Applied Logic},
  volume  = {160},
  number  = {1},
  pages   = {53--81},
  year    = {2009}
}

@article{ESGONO09,
  author    = {Francesc Esteva and
               Lluis Godo and
               Carles Noguera},
  title     = {First-order t-norm based fuzzy logics with truth-constants:
               distinguished semantics and completeness properties},
  journal   = {Ann. Pure Appl. Logic},
  volume    = {161},
  number    = {2},
  year      = {2009},
  pages     = {185-202},
  ee        = {http://dx.doi.org/10.1016/j.apal.2009.05.014},
  bibsource = {DBLP, http://dblp.uni-trier.de}
}

@article{ESGONO10c,
  author  = {Esteva, F. and Godo, L. and Noguera, C.},
  title   = {First-Order T-Norm Based Fuzzy Logics with Truth-Constants},
  journal = {Annals of Pure and Applied Logic},
  volume  = {161},
  number  = {2},
  pages   = {185--202},
  year    = {2010}
}

@misc{FARIGR22,
  title={Foundations of Reasoning with Uncertainty via Real-valued Logics},
  author={Ronald Fagin and Ryan Riegel and Alexander Gray},
  note={arXiv:2008.02429},
  DOI={10.48550/arXiv.2008.02429},
  url={https://arxiv.org/abs/2008.02429},
  year={2022},
  month={Aug}
}

@article{Guller2009,
  author    = {Du\v{s}an Guller},
  title     = {On the refutational completeness of signed binary resolution and hyperresolution},
  journal   = {Fuzzy Sets and Systems},
  volume    = {160},
  number    = {8},
  pages     = {1162--1176},
  year      = {2009},
  urlx       = {https://doi.org/10.1016/j.fss.2008.05.011},
  doix       = {10.1016/j.fss.2008.05.011},
  bibsource = {dblp computer science bibliography, https://dblp.org}
}

@inproceedings{Guller2010,
  author    = {Du\v{s}an Guller},
  title     = {A {DPLL} Procedure for the Propositional {G}{\"{o}}del Logic},
__booktitle = {{ICFC-ICNC} 2010 - Proceedings of the International Conference on   
               Fuzzy Computation and on Neural Computation,
               2010},
  booktitle = {{ICFC-ICNC} 2010 - Proceedings of the International Conference on
               Fuzzy Computation and International Conference on Neural Computation,
               [parts of the International Joint Conference on Computational Intelligence
               {IJCCI} 2010], Valencia, Spain, October 24-26, 2010},
  pages     = {31--42},
  year      = {2010},
  crossref  = {DBLP:conf/ijcci/2010-1},
  timestamp = {Thu, 05 May 2011 15:33:59 +0200},
  biburl    = {http://dblp.uni-trier.de/rec/bib/conf/ijcci/Guller10},
  bibsource = {dblp computer science bibliography, http://dblp.org}
}

@proceedings{DBLP:conf/ijcci/2010-1,
  editor    = {Joaquim Filipe and
               Janusz Kacprzyk},
  title     = {{ICFC-ICNC} 2010 - Proceedings of the International Conference on
               Fuzzy Computation and International Conference on Neural Computation,
               [parts of the International Joint Conference on Computational Intelligence
               {IJCCI} 2010], Valencia, Spain, October 24-26, 2010},
  publisher = {SciTePress},
  year      = {2010},
  isbn      = {978-989-8425-32-4},
  bibsource = {dblp computer science bibliography, http://dblp.org}
}

@inproceedings{Guller2012b,
  author    = {Du\v{s}an Guller},
  title     = {An Order Hyperresolution Calculus for {G}{\"{o}}del Logic - {G}eneral
               First-order Case},
  booktitle = {{IJCCI} 2012 - Proceedings of the 4th International Joint Conference
               on Computational Intelligence, Barcelona, Spain, October 5-7, 2012},
  pages     = {329--342},
  year      = {2012},
  crossref  = {DBLP:conf/ijcci/2012},
  bibsource = {dblp computer science bibliography, http://dblp.org}
}

@proceedings{DBLP:conf/ijcci/2012,
  Ieditor    = {Agostinho C. Rosa and
               Ant{\'{o}}nio Dourado Correia and
               Kurosh Madani and
               Joaquim Filipe and
               Janusz Kacprzyk},
  title     = {{IJCCI} 2012 - Proceedings of the 4th International Joint Conference
               on Computational Intelligence, Barcelona, Spain, October 5-7, 2012},
  publisher = {SciTePress},
  year      = {2012},
  isbn      = {978-989-8565-33-4},
  bibsource = {dblp computer science bibliography, http://dblp.org}
}

@inproceedings{Guller2015c,
  author    = {Du\v{s}an Guller},
  title     = {An Order Hyperresolution Calculus for {G}{\"{o}}del Logic
               with Truth Constants and Equality, Strict Order, {D}elta},
  booktitle = {Proceedings of the 7th International Joint Conference on Computational
               Intelligence {(IJCCI} 2015) - Volume 2: FCTA, Lisbon, Portugal, November
               12-14, 2015},
  pages     = {31--46},
  year      = {2015},
  crossref  = {DBLP:conf/ijcci/2015fcta},
  urlx       = {http://dx.doi.org/10.5220/0005587600310046},
  doix       = {10.5220/0005587600310046},
  bibsource = {dblp computer science bibliography, http://dblp.org}
}

@proceedings{DBLP:conf/ijcci/2015fcta,
  Ieditor    = {Agostinho C. Rosa and
               Juan Juli{\'{a}}n Merelo Guerv{\'{o}}s and
               Ant{\'{o}}nio Dourado and
               Jos{\'{e}} Manuel Cadenas and
               Kurosh Madani and
               Ant{\'{o}}nio E. Ruano and
               Joaquim Filipe},
  title     = {Proceedings of the 7th International Joint Conference on Computational
               Intelligence {(IJCCI} 2015) - Volume 2: FCTA, Lisbon, Portugal, November
               12-14, 2015},
  publisher = {SciTePress},
  year      = {2015},
  urlx       = {http://ieeexplore.ieee.org/xpl/mostRecentIssue.jsp?punumber=7523853},
  isbn      = {978-989-758-157-1},
  bibsource = {dblp computer science bibliography, http://dblp.org}
}

@inproceedings{Guller2016d,
  author    = {Du\v{s}an Guller},
  title     = {Hyperresolution for {P}ropositional {P}roduct Logic},
  booktitle = {Proceedings of the 8th International Joint Conference on Computational
               Intelligence, Porto, Portugal, 
               November 9-11, 2016},
  pages     = {30--41},
  year      = {2016},
  igncrossref  = {DBLP:conf/ijcci/2016fcta},
  urlx       = {http://dx.doi.org/10.5220/0006044300300041},
  doix       = {10.5220/0006044300300041},
  timestampx = {Mon, 28 Nov 2016 18:09:02 +0100},
  biburlx    = {http://dblp.uni-trier.de/rec/bib/conf/ijcci/Guller16},
  bibsourcex = {dblp computer science bibliography, http://dblp.org}
}

@article{Guller2018b,
  author       = {Du\v{s}an Guller},
  title        = {Automated Deduction in {G}{\"{o}}del Logic},
  journal      = {{ACM} Trans. Comput. Log.},
  volume       = {19},
  number       = {3},
  pages        = {18:1--18:28},
  year         = {2018},
  url          = {https://doi.org/10.1145/3218817},
  doi          = {10.1145/3218817},
  bibsource    = {dblp computer science bibliography, https://dblp.org}
}

@incollection{Guller2019a,
  title={Hyperresolution for {P}ropositional {P}roduct Logic with Truth Constants},
  author={Guller, Du{\v{s}}an},
  booktitle={Studies in Computational Intelligence},
  volume={792},
  pages={197--220},
  year={2019},
  publisher={Springer}
}

@article{Guller2019b,
  author       = {Du\v{s}an Guller},
  title        = {Hyperresolution for {G}{\"{o}}del logic with truth constants},
  journal      = {Fuzzy Sets Syst.},
  volume       = {363},
  pages        = {1--65},
  year         = {2019},
  url          = {https://doi.org/10.1016/j.fss.2018.09.008},
  doi          = {10.1016/J.FSS.2018.09.008},
  bibsource    = {dblp computer science bibliography, https://dblp.org}
}

@article{Guller2024a,
  author       = {Dusan Guller},
  title        = {A {DPLL} Procedure with Dichotomous Branching for Propositional Product
                  Logic},
  journal      = {Int. J. Uncertain. Fuzziness Knowl. Based Syst.},
  volume       = {32},
  number       = {8},
  pages        = {1185--1213},
  year         = {2024},
  url          = {https://doi.org/10.1142/S0218488524500296},
  doi          = {10.1142/S0218488524500296},
  bibsource    = {dblp computer science bibliography, https://dblp.org}
}

@article{Guller2024b,
  title={A Proof Calculus for Automated Deduction in Propositional Product Logic},
  author={Guller, Du{\v{s}}an},
  journal={Mathematics},
  volume={12},
  number={23},
  pages={3805},
  year={2024},
  publisher={MDPI AG}
}

@inproceedings{Guller2025,
  title={On multi-step fuzzy inference in {G}{\"o}del logic},
  author={Guller, Du{\v{s}}an},
  booktitle={2025 11th International Conference on Systems and Informatics (ICSAI)},
  pages={1--13},
  year={2025},
  organization={IEEE}
}

@article{Hah94a,
  author    = {Reiner H{\"a}hnle},
  title     = {Many-Valued Logic and Mixed Integer Programming},
  journal   = {Ann. Math. Artif. Intell.},
  volume    = {12},
  number    = {3-4},
  year      = {1994},
  pages     = {231-263},
  ee        = {http://dx.doi.org/10.1007/BF01530787},
  bibsource = {DBLP, http://dblp.uni-trier.de}
}

@article{Hah94b,
  author    = {Reiner H{\"a}hnle},
  title     = {Short Conjunctive Normal Forms in Finitely Valued Logics},
  journal   = {J. Log. Comput.},
  volume    = {4},
  number    = {6},
  year      = {1994},
  pages     = {905--927},
  bibsource = {DBLP, http://dblp.uni-trier.de}
}

@article{Hah97b,
  author    = {Reiner H{\"a}hnle},
  title     = {Proof theory of many-valued logic--linear optimization--logic
               design: connections and interactions},
  journal   = {Soft Comput.},
  volume    = {1},
  number    = {3},
  year      = {1997},
  pages     = {107-119},
  ee        = {http://dx.doi.org/10.1007/s005000050012},
  bibsource = {DBLP, http://dblp.uni-trier.de}
}

@book{Haj01,
  title={Metamathematics of Fuzzy Logic},
  author={H{\'a}jek, P.},
  isbn={9781402003707},
  lccn={98030404},
  series={Trends in Logic},
  urlx={http://books.google.sk/books?id=Eo-e8Pi-HmwC},
  year={2001},
  publisher={Springer}
}

@article{HAGOES96,
  author    = {Petr H{\'a}jek and
               Lluis Godo and
               Francesc Esteva},
  title     = {A complete many-valued logic with product-conjunction},
  journal   = {Arch. Math. Log.},
  volume    = {35},
  number    = {3}, 
  year      = {1996},
  pages     = {191-208},
  ee        = {http://dx.doi.org/10.1007/BF01268618},
  bibsource = {DBLP, http://dblp.uni-trier.de}
}

@incollection{HAMONO11,
  author    = {H{\'a}jek, Petr and Montagna, Franco and Noguera, Carles},
  title     = {Arithmetical Complexity of First-Order Fuzzy Logics},
  booktitle = {Handbook of Mathematical Fuzzy Logic, Volume 2},
  editor    = {Cintula, Petr and H{\'a}jek, Petr and Noguera, Carles},
  series    = {Studies in Logic: Mathematical Logic and Foundations},
  volume    = {38},
  pages     = {853--908},
  publisher = {College Publications},
  address   = {London},
  year      = {2011}
}

@article{Lar80,
  title={Industrial applications of fuzzy logic control},
  author={Larsen, P Martin},
  journal={International Journal of Man-Machine Studies},
  volume={12},
  number={1},
  pages={3--10},
  year={1980},
  publisher={Elsevier}
}

@article{MEOLGA04,
  author    = {George Metcalfe and
               Nicola Olivetti and
               Dov M. Gabbay},
  title     = {Analytic Calculi for Product Logics},
  journal   = {Arch. Math. Log.},
  volume    = {43},
  number    = {7}, 
  year      = {2004},
  pages     = {859-890},
  ee        = {http://dx.doi.org/10.1007/s00153-004-0225-3},
  bibsource = {DBLP, http://dblp.uni-trier.de}
}

@article{Mon01,
  author  = {Franco Montagna},
  title   = {Three complexity problems in quantified fuzzy logic},
  journal = {Studia Logica},
  volume  = {68},
  number  = {1},
  pages   = {143--152},
  year    = {2001},
  doix    = {10.1023/A:1011958407631}
}

@inproceedings{Mon06,
  author    = {Franco Montagna},
  title     = {Notes on Strong Completeness in {{\L}}ukasiewicz, {P}roduct and {BL}
               Logics and in Their First-Order Extensions},
  booktitle = {Algebraic and Proof-theoretic Aspects of Non-classical Logics, Papers
               in Honor of Daniele Mundici on the Occasion of His 60th birthday},
  pages     = {247--274},
  year      = {2006},
  crossref  = {DBLP:conf/birthday/2006mundici},
  urlx       = {http://dx.doi.org/10.1007/978-3-540-75939-3\_15},
  doix       = {10.1007/978-3-540-75939-3\_15},
  bibsource = {dblp computer science bibliography, http://dblp.org}
}

@proceedings{DBLP:conf/birthday/2006mundici,
  editor    = {Stefano Aguzzoli and
               Agata Ciabattoni and
               Brunella Gerla and
               Corrado Manara and
               Vincenzo Marra},
  title     = {Algebraic and Proof-theoretic Aspects of Non-classical Logics, Papers
               in Honor of Daniele Mundici on the Occasion of His 60th birthday},
  series    = {Lecture Notes in Computer Science},
  volume    = {4460},
  publisher = {Springer},
  year      = {2007},
  isbn      = {978-3-540-75938-6},
  bibsource = {dblp computer science bibliography, http://dblp.org}
}

@article{MONO10,
  author    = {Montagna, Franco and Noguera, Carles},
  title     = {Arithmetical Complexity of First-Order Predicate Fuzzy Logics Over Distinguished Semantics},
  journal   = {Journal of Logic and Computation},
  volume    = {20},
  number    = {2},
  pages     = {399--424},
  year      = {2010},
  doi       = {10.1093/logcom/exn052}
}

@article{MOSH57,
  title={On the structure of semigroups on a compact manifold with boundary},
  author={Mostert, Paul S and Shields, Allen L},
  journal={Annals of Mathematics},
  pages={117--143},
  year={1957},
  publisher={JSTOR}
}

@inproceedings{NOROWE98,
  author    = {Andreas Nonnengart and
               Georg Rock and
               Christoph Weidenbach},
  title     = {On Generating Small Clause Normal Forms},
  year      = {1998},
  pages     = {397-411},
  ee        = {http://link.springer.de/link/service/series/0558/bibs/1421/14210397.htm},
  igneditor    = {Claude Kirchner and
               H{\'e}l{\`e}ne Kirchner},
  booktitle = {Proceedings of the 15th International Conference
               on Automated Deduction, Lindau, Germany, July 5-10, 1998},
  publisher = {Springer},
  series    = {LNCS},
  volume    = {1421},
  isbn      = {3-540-64675-2},
  bibsource = {DBLP, http://dblp.uni-trier.de}
}

@book{NOPEMO99,
  title={Mathematical Principles of Fuzzy Logic},
  author={Nov{\'a}k, V. and Perfilieva, I. and Mo{\v{c}}ko{\v{r}}, J.},
  isbn={9780792385950},
  lccn={99037210},
  series={The Springer International Series in Engineering and Computer Science},
  urlx={http://books.google.sk/books?id=pJeu6Ue65S4C},
  year={1999},
  publisher={Springer US}
}

@book{NOPEDV16,
  title={Insight into Fuzzy Modeling},
  author={Nov{\'a}k, V. and Perfilieva, I. and Dvo{\v{r}}{\'a}k, A.},
  year={2016},
  publisher={John Wiley \& Sons}
}

@article{Pav79,
	volume = {25},
	number = {3-6, 7-12, 25-29},
	author = {Jan Pavelka},
	title = {On Fuzzy Logic {I}, {II}, {III}},
	journal = {Math. Log. Q.},
	year = {1979},
	pages = {45--52, 119--134, 447--464}
}

@article{PLGR86,
  author    = {David A. Plaisted and
               Steven Greenbaum},
  title     = {A Structure-Preserving Clause Form Translation},
  journal   = {J. Symb. Comput.},
  volume    = {2},
  number    = {3},
  year      = {1986},
  pages     = {293-304},
  bibsource = {DBLP, http://dblp.uni-trier.de}
}

@article{Rob65,
 author = {Robinson, J. A.},
 title = {A Machine-Oriented Logic Based on the Resolution Principle},
 journal = {J. ACM},
 issue_date = {Jan. 1965},
 volume = {12},
 number = {1},
 month = jan,
 year = {1965},
 issn = {0004-5411},
 pages = {23--41},
 numpages = {19},
 urlx = {http://doi.acm.org/10.1145/321250.321253},
 doix = {10.1145/321250.321253},
 acmid = {321253},
 publisher = {ACM},
 address = {New York, NY, USA},
}

@article{Rob65b,
 author = {Robinson, J. A.},
 title = {Automatic deduction with hyper-resolution},
 journal = {Internat. J. Comput. Math.},
 issue_date = {1965},
 volume = {1},
 number = {3},
 month = {},  
 year = {1965},
 issn = {},
 pages = {227--234},
 numpages = {},
 urlx = {},
 doix = {},
 acmid = {},
 publisher = {},
 address = {},  
}

@article{SACIESGONO06,
  author    = {Petr Savick{\'y} and
               Roberto Cignoli and
               Francesc Esteva and
               Lluis Godo and
               Carles Noguera},
  title     = {On {P}roduct Logic with Truth-constants},
  journal   = {J. Log. Comput.}, 
  volume    = {16},
  number    = {2},
  year      = {2006},
  pages     = {205-225},
  ee        = {http://dx.doi.org/10.1093/logcom/exi075},
  bibsource = {DBLP, http://dblp.uni-trier.de}
}

@inproceedings{She04,
  author    = {Daniel Sheridan},
  title     = {The Optimality of a Fast {CNF} Conversion and its Use with {SAT}},
  booktitle = {{SAT} 2004 - The Seventh International Conference on Theory and Applications
               of Satisfiability Testing, Vancouver, BC, Canada, May 10-13, 2004,
               Online Proceedings},
  year      = {2004},
  crossref  = {DBLP:conf/sat/2004},
  url       = {http://www.satisfiability.org/SAT04/programme/114.pdf},
  bibsource = {dblp computer science bibliography, https://dblp.org}
}

@proceedings{DBLP:conf/sat/2004,
  title     = {{SAT} 2004 - The Seventh International Conference on Theory and Applications
               of Satisfiability Testing, Vancouver, BC, Canada, May 10-13, 2004,
               Online Proceedings},
  year      = {2004},
  bibsource = {dblp computer science bibliography, https://dblp.org}
}

@incollection{Tse70,
author={Tseitin, G. S.},
title={On the Complexity of Derivation in Propositional Calculus},
bookTitle={Automation of Reasoning 2: Classical Papers on Computational Logic 1967--1970},
pages={466--483},
igncrossref={SiekmannAutomation},
year={1983},
publisher={Springer}
}

@article{VIBOESGO17,
  author    = {Amanda Vidal and
               F{\'{e}}lix Bou and
               Francesc Esteva and
               Lluis Godo},
  title     = {On strong standard completeness in some {MTL}$\mbox{}_{\mathrm{\Delta}}$ expansions},
  journal   = {Soft Comput.},
  volume    = {21},
  number    = {1},
  pages     = {125--147},
  year      = {2017},
  urlx       = {http://dx.doi.org/10.1007/s00500-016-2338-0},
  doix       = {10.1007/s00500-016-2338-0},
  bibsource = {dblp computer science bibliography, http://dblp.org}
}

\section{Appendix}
\label{S7}

\subsection{A computational point of view}
\label{S3.1}

From a computational point of view, the worst case time and space complexity will be estimated using the logarithmic cost measurement.
Notice that if the estimated upper bound on the space complexity is equal to the estimated upper bound on the time complexity for some algorithm, then it will not explicitly be stated.
Let $n_s\in \mbb{N}$ ($n_s$ can be viewed as an offset in the memory) and $E$ be either a term or a formula or an order clause or a finite theory or a finite order clausal theory.
$E$ can be represented by a tree-like data structure ${\mc D}(E)$ having vertices being data records.
In Table \ref{tab0}, we introduce all possible forms of data record.
\begin{table}
\caption{Forms of data record}
\label{tab0}
\begin{minipage}[t]{\linewidth}
\footnotesize
\begin{IEEEeqnarray*}{LL}
\hline \hline \\[1mm]
\text{\bf Expression} & \text{\bf Data record} \\[1mm]
\hline \\[2mm]
x_\mi{index}\in \mi{Var}, \mi{index}\in \mbb{I}
& \framebox{$x,\mi{index}$} \\[1mm]
f_\mi{index}(t_1,\dots,t_n), f_\mi{index}\in \mi{Func}, \mi{index}\in \mbb{I}, t_i\in \mi{Term}
& \framebox{$f,\mi{index},\mi{pointer}_{t_1},\dots,\mi{pointer}_{t_n}$} \\[1mm]
p_\mi{index}(t_1,\dots,t_n), p_\mi{index}\in \mi{Pred}, \mi{index}\in \mbb{I}, t_i\in \mi{Term}
& \framebox{$p,\mi{index},\mi{pointer}_{t_1},\dots,\mi{pointer}_{t_n}$} \\[1mm]
c\in \{\gz,\gu\}\cup \overline{C}
& \framebox{$c$} \\[1mm]
\diamond \phi_1, \phi_1\in \mi{Form}, \diamond\in \{\neg,\del\}
& \framebox{$\diamond,\mi{pointer}_{\phi_1}$} \\[1mm]
\phi_1\diamond \phi_2, \phi_i\in \mi{Form}, \diamond\in \{\wedge,\swedge,\vee,\rightarrow,\leftrightarrow,\geql,\gleq,\gle\} 
& \framebox{$\diamond,\mi{pointer}_{\phi_1},\mi{pointer}_{\phi_2}$} \\[1mm] 
Q x_\mi{index}\, \phi_1, Q\in \{\forall,\exists\}, x_\mi{index}\in \mi{Var}, \phi_1\in \mi{Form}
& \framebox{$Q,\mi{pointer}_{x_\mi{index}},\mi{pointer}_{\phi_1}$} \\[1mm]
a^r, a\in \mi{Atom}\cup \overline{C}\cup \mi{QAtom}, r=\frac{s_1}{s_2}, s_1, s_2\geq 1, \mi{gcd}(s_1,s_2)=1 \qquad
& \framebox{$\uparrow,\mi{pointer}_a,s_1,s_2$} \\[1mm]
\{p\}\subseteq \mi{Pow} 
& \framebox{$\&,\mi{pointer}_p$} \\[1mm]
p\swedge \Cn, p\in \mi{Pow}, \Cn\in \mi{Conj}
& \framebox{$\&,\mi{pointer}_p,\mi{pointer}_\Cn$} \\[1mm] 
\varepsilon_1\diamond \varepsilon_2, \varepsilon_i\in \{\gz,\gu\}\cup \mi{Conj}, \diamond\in \{\geql,\gleq,\gle\}
& \framebox{$\diamond,\mi{pointer}_{\varepsilon_1},\mi{pointer}_{\varepsilon_2}$} \\[1mm]
\square\in \mi{OrdCl} 
& \framebox{$\square$} \\[1mm]
l\vee C, l\in \mi{OrdLit}, C\in \mi{OrdCl} 
& \framebox{$|,\mi{pointer}_l,\mi{pointer}_C$} \\[1mm]
\emptyset\subseteq \mi{Form}, \mi{OrdCl} 
& \framebox{$\emptyset$} \\[1mm]
\{\phi\}\cup T, \phi\in \mi{Form}, T\subseteq_{\mc F} \mi{Form}, \phi\not\in T 
& \framebox{$\&,\mi{pointer}_\phi,\mi{pointer}_T$} \\[1mm]
\{C\}\cup S, C\in \mi{OrdCl}, S\subseteq_{\mc F} \mi{OrdCl}, C\not\in S 
& \framebox{$\&,\mi{pointer}_C,\mi{pointer}_S$} \\[2mm] 
\hline \hline
\end{IEEEeqnarray*}
$\mi{pointer}_E$ denotes a pointer which references ${\mc D}(E)$.
\end{minipage}
\end{table}
Concerning Table \ref{tab0}, a data record consists of a field of length in $O(1)$ and of a constant number (with respect to the size of the input) of indices, pointers, and exponents.
The variable, function, and predicate symbols occurring in $E$ can be indexed by indices of the form $(n_s,j)\in \mbb{I}$.
The number of indices occurring in ${\mc D}(E)$ is in $O(|E|)$ and the length of an index in $O(\log (1+n_s)+\log (1+|E|))$.
We set an upper bound on the length of a pointer to $O(\log (1+n_s)+\log (1+|E|))$; which will be verified later as sufficient.
The data record for a power $a^r$, $a\in \mi{Atom}\cup \overline{C}\cup \mi{QAtom}$, $r=\frac{s_1}{s_2}$, $s_1, s_2\geq 1$, $\mi{gcd}(s_1,s_2)=1$, occurring in $E$ is 
of the form \framebox{$\uparrow,\mi{pointer}_a,s_1,s_2$} and $|a^r|=|a|+s_1\cdot s_2\leq |E|$.
Hence, the sum of the lengths of the exponents $s_1$ and $s_2$ is in $O(\log s_1 +\log s_2)=O(\log (s_1\cdot s_2))\subseteq O(\log |a^r|)=O(\log (|a|+s_1\cdot s_2))\subseteq O(\log (1+|E|))$.
So, the length of a data record of ${\mc D}(E)$ is in $O(\log (1+n_s)+\log (1+|E|))$.
It suffices to consider only elementary operations on fields, indices, pointers, and exponents in data records of ${\mc D}(E)$.
For simplicity, we shall call them elementary operations on ${\mc D}(E)$.
We get that the time complexity of an elementary operation on ${\mc D}(E)$ is of the order of the length of a data record of ${\mc D}(E)$, i.e. in $O(\log (1+n_s)+\log (1+|E|))$.
The number of data records occurring in ${\mc D}(E)$ is in $O(|E|)$, and the size of ${\mc D}(E)$ is in $O(|E|\cdot (\log (1+n_s)+\log (1+|E|)))$.
It remains to verify whether the upper bound on the length of a pointer is sufficient for addressing in ${\mc D}(E)$.
$O(\log (|E|\cdot (\log (1+n_s)+\log (1+|E|))))=O(\log (1+|E|)+\log (\log (1+n_s)+\log (1+|E|)))\subseteq O(\log (1+|E|)+\log \log (2+n_s)+\log \log (2+|E|))\subseteq O(\log (1+n_s)+\log (1+|E|))$.
So, the upper bound is sufficient.

Let ${\mc A}$ be an algorithm with inputs $E_0$, $E_1$ which uses only $E_i$, $i=0,\dots,q$, 
where $E_i$ is either a term or a formula or an order clause or a finite theory or a finite order clausal theory;
$q\geq 1$ is a constant (with respect to the size of the input);
there exists a constant $r\geq 1$ satisfying, for all $i\leq q$, $|E_i|\in O(|E_0|^r+|E_1|^r)$.
$\#{\mc O}_{\mc A}(E_0,E_1)\geq 1$ denotes the number of all elementary operations executed by ${\mc A}$;%
\footnote{If the algorithm in question is not explicitly designated, we shall only write $\#{\mc O}(E_0,E_1)$.}
we assume that ${\mc A}$ executes at least one elementary operation.
The length of a data record is in $O(\log (1+n_s)+\log (1+|E_0|+|E_1|))$.
The time complexity of an elementary operation on ${\mc D}(E_i)$, $i=0,\dots,q$, executed by ${\mc A}$ is in $O(\log (1+n_s)+\log (1+|E_0|+|E_1|))$.
The number of data records occurring in ${\mc D}(E_i)$, $i=0,\dots,q$, is in $O(|E_0|^r+|E_1|^r)$.
The size of ${\mc D}(E_i)$, $i=0,\dots,q$, {\it area of data records}, is in $O((|E_0|^r+|E_1|^r)\cdot (\log (1+n_s)+\log (1+|E_0|+|E_1|)))$.

${\mc A}$ also uses several auxiliary data structures: {\it stack}, {\it index generator}, and {\it addressing unit}.
{\it stack} consists of a finite number of frames.
A frame is of the form \framebox{$\mi{field},\mi{pointer}$} where $\mi{field}$ is of length in $O(1)$, and 
$\mi{pointer}$ is a copy of that occurring in ${\mc D}(E_i)$, $i=0,\dots,q$, of length in $O(\log (1+n_s)+\log (1+|E_0|+|E_1|))$.
The length of a frame of {\it stack} is in $O(\log (1+n_s)+\log (1+|E_0|+|E_1|))$.
The time complexity of an elementary operation on {\it stack} executed by ${\mc A}$ is in $O(\log (1+n_s)+\log (1+|E_0|+|E_1|))$.
The size of {\it stack} is in $O(\#{\mc O}_{\mc A}(E_0,E_1)\cdot (\log (1+n_s)+\log (1+|E_0|+|E_1|)))$.

{\it index generator} serves for generating fresh predicate symbols of the form $\tilde{p}_\mbbm{i}\in \tilde{\mbb{P}}$.
It consists of a constant number of indices of length in $O(\log (1+n_s)+\log (1+|E_0|+|E_1|))$. 
The size of {\it index generator} is in $O(\log (1+n_s)+\log (1+|E_0|+|E_1|))$.
The time complexity of an elementary operation on {\it index generator} executed by ${\mc A}$ is in $O(\log (1+n_s)+\log (1+|E_0|+|E_1|))$.

{\it addressing unit} serves for addressing in the memory used by ${\mc A}$ and consists of a constant number of address registers. 
The memory can be arranged as follows: 
\begin{equation*}
\Big[\ \framebox{{\it stack\vphantom{g}}} \qquad \framebox{{\it index generator}} \qquad \framebox{{\it addressing unit}} \qquad \framebox{{\it area of data records}}\ \Big].     
\end{equation*}
An address register has to be able to reference an arbitrary address in the memory.
We set an upper bound on the length of an address register to $O(\log (1+n_s)+\log (\#{\mc O}_{\mc A}(E_0,E_1)+|E_0|+|E_1|))$; which will be verified later as sufficient.
The size of {\it addressing unit} is in $O(\log (1+n_s)+\log (\#{\mc O}_{\mc A}(E_0,E_1)+|E_0|+|E_1|))$.
The time complexity of an elementary operation on {\it addressing unit} executed by ${\mc A}$ is in $O(\log (1+n_s)+\log (\#{\mc O}_{\mc A}(E_0,E_1)+|E_0|+|E_1|))$.
The size of the memory is the total size of {\it stack}, {\it index generator}, {\it addressing unit}, and {\it area of data records} in 
\begin{alignat*}{1}
& O(\#{\mc O}_{\mc A}(E_0,E_1)\cdot (\log (1+n_s)+\log (1+|E_0|+|E_1|))+ \\
& \phantom{O(}
    \log (1+n_s)+\log (1+|E_0|+|E_1|)+ \\
& \phantom{O(}
    \log (1+n_s)+\log (\#{\mc O}_{\mc A}(E_0,E_1)+|E_0|+|E_1|)+ \\
& \phantom{O(}
    (|E_0|^r+|E_1|^r)\cdot (\log (1+n_s)+\log (1+|E_0|+|E_1|)))= \\
& O((\#{\mc O}_{\mc A}(E_0,E_1)+|E_0|^r+|E_1|^r)\cdot (\log (1+n_s)+\log (1+|E_0|+|E_1|))).
\end{alignat*}
It remains to verify whether the upper bound on the length of an address register is sufficient.
\begin{alignat*}{1}
& O(\log ((\#{\mc O}_{\mc A}(E_0,E_1)+|E_0|^r+|E_1|^r)\cdot (\log (1+n_s)+\log (1+|E_0|+|E_1|))))= \\
& O(\log (\#{\mc O}_{\mc A}(E_0,E_1)+|E_0|^r+|E_1|^r)+\log (\log (1+n_s)+\log (1+|E_0|+|E_1|)))\subseteq \\
& O(\log (\#{\mc O}_{\mc A}(E_0,E_1)+|E_0|+|E_1|)+\log \log (2+n_s)+\log \log (2+|E_0|+|E_1|))\subseteq \\ 
& O(\log (1+n_s)+\log (\#{\mc O}_{\mc A}(E_0,E_1)+|E_0|+|E_1|)).
\end{alignat*}
So, the upper bound is sufficient.

We assume that ${\mc A}$ executes only elementary operations on {\it stack}, {\it index generator}, {\it addressing unit}, and {\it area of data records}.
We get that the time complexity of an elementary operation executed by ${\mc A}$ is in $O(\log (1+n_s)+\log (\#{\mc O}_{\mc A}(E_0,E_1)+|E_0|+|E_1|))$.
We conclude that
\begin{alignat}{1}
\label{eq00t}   
& \begin{minipage}[t]{\linewidth-15mm}
  the time complexity of ${\mc A}$ on $E_0$ and $E_1$ is in $O(\#{\mc O}_{\mc A}(E_0,E_1)\cdot (\log (1+n_s)+\log (\#{\mc O}_{\mc A}(E_0,E_1)+|E_0|+|E_1|)))$;                  
  \end{minipage}
\end{alignat}
\begin{alignat}{1}
\label{eq00s}     
& \begin{minipage}[t]{\linewidth-15mm}
  the space complexity of ${\mc A}$ on $E_0$ and $E_1$ is in $O((\#{\mc O}_{\mc A}(E_0,E_1)+|E_0|^r+|E_1|^r)\cdot (\log (1+n_s)+\log (1+|E_0|+|E_1|)))$.
  \end{minipage}
\end{alignat}

\subsection{Full proof of Lemma \ref{le11}}
\label{S7.1a}

\begin{proof}
We proceed by induction on the structure of $\theta$.

Case 1 (the base case):
$\theta\in \mi{Atom}_{\mc L}\cup \{\gz,\gu\}\cup \overline{C}_{\mc L}$.
We put $n_J=j_\mbbm{i}$ and $J=\{(n_\theta,j) \,|\, j_\mbbm{i}+1\leq j\leq n_J\}\subseteq \{(n_\theta,j) \,|\, j\in \mbb{N}\}\subseteq \mbb{I}$. 
Then $\mbbm{i}\not\in J=\{(n_\theta,j) \,|\, j_\mbbm{i}+1\leq j\leq n_J\}=\{(n_\theta,j) \,|\, j_\mbbm{i}+1\leq j\leq j_\mbbm{i}\}=\emptyset$,
$\theta\not\in \{\gz,\gu\}$, $\theta\in \mi{Atom}_{\mc L}\cup \overline{C}_{\mc L}$, 
$\tilde{p}_\mbbm{i}\in \tilde{\mbb{P}}$, $\mi{ar}(\tilde{p}_\mbbm{i})=|\bar{x}|$, $\tilde{\mbb{P}}\cap \mi{Pred}_{\mc L}=\emptyset$, $\tilde{p}_\mbbm{i}\not\in \mi{Pred}_{\mc L}$, 
$\tilde{p}_\mbbm{i}(\bar{x})\in \mi{Atom}_{{\mc L}\cup \{\tilde{p}_\mbbm{i}\}}$,
$\tilde{p}_\mbbm{i}(\bar{x})\geql \theta\in \mi{OrdLit}_{{\mc L}\cup \{\tilde{p}_\mbbm{i}\}}$.
We put $S=\{\tilde{p}_\mbbm{i}(\bar{x})\geql \theta\}\subseteq_{\mc F} \mi{OrdCl}_{{\mc L}\cup \{\tilde{p}_\mbbm{i}\}}$.

(a,c--e) can be proved straightforwardly.

Hence, $\tilde{p}_\mbbm{i}(\bar{x})\leftrightarrow \theta\in \mi{Form}_{{\mc L}\cup \{\tilde{p}_\mbbm{i}\}}$;
for every interpretation ${\mf A}$ of ${\mc L}\cup \{\tilde{p}_\mbbm{i}\}$, for all $e\in {\mc S}_{\mf A}$,
${\mf A}\models_e \tilde{p}_\mbbm{i}(\bar{x})\leftrightarrow \theta$ if and only if
$\|\tilde{p}_\mbbm{i}(\bar{x})\leftrightarrow \theta\|_e^{\mf A}=
 (\|\tilde{p}_\mbbm{i}(\bar{x})\|_e^{\mf A}\frightarrow \|\theta\|_e^{\mf A})\fwedge 
 (\|\theta\|_e^{\mf A}\frightarrow \|\tilde{p}_\mbbm{i}(\bar{x})\|_e^{\mf A})=1$ if and only if
$\|\tilde{p}_\mbbm{i}(\bar{x})\|_e^{\mf A}\frightarrow \|\theta\|_e^{\mf A}=1$, $\|\theta\|_e^{\mf A}\frightarrow \|\tilde{p}_\mbbm{i}(\bar{x})\|_e^{\mf A}=1$ if and only if
$\|\tilde{p}_\mbbm{i}(\bar{x})\|_e^{\mf A}\leq \|\theta\|_e^{\mf A}$, $\|\theta\|_e^{\mf A}\leq \|\tilde{p}_\mbbm{i}(\bar{x})\|_e^{\mf A}$ if and only if
$\|\tilde{p}_\mbbm{i}(\bar{x})\|_e^{\mf A}=\|\theta\|_e^{\mf A}$ if and only if
$\|\tilde{p}_\mbbm{i}(\bar{x})\geql \theta\|_e^{\mf A}=\|\tilde{p}_\mbbm{i}(\bar{x})\|_e^{\mf A}\feql \|\theta\|_e^{\mf A}=1$ if and only if
${\mf A}\models_e \tilde{p}_\mbbm{i}(\bar{x})\geql \theta$;
${\mf A}\models \tilde{p}_\mbbm{i}(\bar{x})\leftrightarrow \theta$ if and only if ${\mf A}\models S=\{\tilde{p}_\mbbm{i}(\bar{x})\geql \theta\}$;
there exists an interpretation ${\mf A}$ of ${\mc L}\cup \{\tilde{p}_\mbbm{i}\}$ satisfying ${\mf A}\models \tilde{p}_\mbbm{i}(\bar{x})\leftrightarrow \theta$ if and only if 
there exists an interpretation ${\mf A}'$ of ${\mc L}\cup \{\tilde{p}_\mbbm{i}\}$ satisfying ${\mf A}'\models S$; 
${\mf A}={\mf A}'={\mf A}'|_{{\mc L}\cup \{\tilde{p}_\mbbm{i}\}}$;
(b) holds.

Case 2 (the induction case): 
$\theta\in \mi{Form}_{\mc L}-(\mi{Atom}_{\mc L}\cup \{\gz,\gu\}\cup \overline{C}_{\mc L})$.
We have that (c,d) of Lemma \ref{le111} hold for $\theta$.
Then $\theta\not\in \mi{Atom}_{\mc L}$, $\theta\not\in \{\gz,\gu\}\cup \overline{C}_{\mc L}$;
$\theta$ does not contain $\neg$ and $\del$; 
either $\theta\in \{\gz,\gu\}\cup \overline{C}_{\mc L}$, 
or for every subformula of $\theta$ of the form $\theta_1\diamond \theta_2$, $\theta_i\in \mi{Form}_{\mc L}$, $\diamond\in \{\wedge,\vee,\leftrightarrow,\gleq\}$, 
for both $i$, $\theta_i\neq \gz, \gu$, $\{\theta_1,\theta_2\}\not\subseteq \overline{C}_{\mc L}$, and
for every subformula of $\theta$ of the form $\theta_1\swedge \theta_2$, $\theta_i\in \mi{Form}_{\mc L}$, for both $i$, $\theta_i\neq \gz, \gu$, and
for every subformula of $\xi$ of the form $\xi_1\rightarrow \xi_2$, $\xi_i\in \mi{Form}_{\mc L}$, $\xi_1\neq \gz, \gu$, $\xi_2\neq \gu$, 
if $\xi_2=\gz$, $\xi_1\not\in \overline{C}_{\mc L}$,
if $\{\xi_1,\xi_2\}\subseteq \overline{C}_{\mc L}$, $\underline{\xi_1}>\underline{\xi_2}$, and
for every subformula of $\theta$ of the form $\theta_1\geql \theta_2$, $\theta_i\in \mi{Form}_{\mc L}$, $\theta_1\not\in \{\gz,\gu\}\cup \overline{C}_{\mc L}$, and
for every subformula of $\theta$ of the form $\theta_1\gle \theta_2$, $\theta_i\in \mi{Form}_{\mc L}$, $\theta_1\neq \gu$, $\theta_2\neq \gz$, $\{\theta_1,\theta_2\}\not\subseteq \{\gz,\gu\}\cup \overline{C}_{\mc L}$, and
for every subformula of $\theta$ of the form $Q x\, \theta_1$, $Q\in \{\forall,\exists\}$, $x\in \mi{Var}_{\mc L}$, $\theta_1\in \mi{Form}_{\mc L}$, $\theta_1\not\in \{\gz,\gu\}\cup \overline{C}_{\mc L}$;
either $\theta=\theta_1\diamond \theta_2$, $\theta_i\in \mi{Form}_{\mc L}-\{\gz,\gu\}$, $\diamond\in \{\wedge,\swedge,\vee,\rightarrow,\leftrightarrow,\geql,\gleq,\gle\}$,
or $\theta=\theta_1\rightarrow \gz$ or $\theta=\theta_1\geql \gz$ or $\theta=\theta_1\geql \gu$ or $\theta=\gz\gle \theta_1$ or $\theta=\theta_1\gle \gu$ 
or $\theta=Q x\, \theta_1$, $\theta_1\in \mi{Form}_{\mc L}-(\{\gz,\gu\}\cup \overline{C}_{\mc L})$, $Q\in \{\forall,\exists\}$, $x\in \mi{Var}_{\mc L}$.
We distinguish two cases for $\theta$.

Case 2.1 (the binary interpolation case): 
$\theta=\theta_1\diamond \theta_2$, $\theta_i\in \mi{Form}_{\mc L}-\{\gz,\gu\}$, $\diamond\in \{\wedge,\swedge,\vee,\rightarrow,\leftrightarrow,\geql,\gleq,\gle\}$.
We have that (c,d) of Lemma \ref{le111} hold for $\theta$, $\mi{vars}(\theta)\subseteq \mi{vars}(\bar{x})$.
Then, for both $i$, 
(c,d) of Lemma \ref{le111} hold for $\theta_i$; 
$\mi{vars}(\theta_i)\subseteq \mi{vars}(\theta)\subseteq \mi{vars}(\bar{x})$.
We put $j_{\mbbm{i}_1}=j_\mbbm{i}+1$ and $\mbbm{i}_1=(n_\theta,j_{\mbbm{i}_1})\in \{(n_\theta,j) \,|\, j\in \mbb{N}\}\subseteq \mbb{I}$. 
Hence, $\tilde{p}_{\mbbm{i}_1}\in \tilde{\mbb{P}}$.
We put $\mi{ar}(\tilde{p}_{\mbbm{i}_1})=|\bar{x}|$.
Then, by the induction hypothesis for $j_{\mbbm{i}_1}$, $\theta_1$, $\mbbm{i}_1$, and $\tilde{p}_{\mbbm{i}_1}$,
there exist $n_{J_1}\geq j_{\mbbm{i}_1}$, $J_1=\{(n_\theta,j) \,|\, j_{\mbbm{i}_1}+1\leq j\leq n_{J_1}\}\subseteq \{(n_\theta,j) \,|\, j\in \mbb{N}\}\subseteq \mbb{I}$, $\mbbm{i}_1\not\in J_1$,
$S_1\subseteq_{\mc F} \mi{OrdCl}_{{\mc L}\cup \{\tilde{p}_{\mbbm{i}_1}\}\cup \{\tilde{p}_\mbbm{j} \,|\, \mbbm{j}\in J_1\}}$ satisfying that
(a--e) hold for $J_1$, $\theta_1$, $\tilde{p}_{\mbbm{i}_1}$, and $S_1$.
We put $j_{\mbbm{i}_2}=n_{J_1}+1$ and $\mbbm{i}_2=(n_\theta,j_{\mbbm{i}_2})\in \{(n_\theta,j) \,|\, j\in \mbb{N}\}\subseteq \mbb{I}$.
Hence, $\tilde{p}_{\mbbm{i}_2}\in \tilde{\mbb{P}}$.
We put $\mi{ar}(\tilde{p}_{\mbbm{i}_2})=|\bar{x}|$.
Then, by the induction hypothesis for $j_{\mbbm{i}_2}$, $\theta_2$, $\mbbm{i}_2$, and $\tilde{p}_{\mbbm{i}_2}$,
there exist $n_{J_2}\geq j_{\mbbm{i}_2}$, $J_2=\{(n_\theta,j) \,|\, j_{\mbbm{i}_2}+1\leq j\leq n_{J_2}\}\subseteq \{(n_\theta,j) \,|\, j\in \mbb{N}\}\subseteq \mbb{I}$, $\mbbm{i}_2\not\in J_2$,
$S_2\subseteq_{\mc F} \mi{OrdCl}_{{\mc L}\cup \{\tilde{p}_{\mbbm{i}_2}\}\cup \{\tilde{p}_\mbbm{j} \,|\, \mbbm{j}\in J_2\}}$ satisfying that
(a--e) hold for $J_2$, $\theta_2$, $\tilde{p}_{\mbbm{i}_2}$, and $S_2$.
We put $n_J=n_{J_2}$ and $J=\{(n_\theta,j) \,|\, j_\mbbm{i}+1\leq j\leq n_J\}\subseteq \{(n_\theta,j) \,|\, j\in \mbb{N}\}\subseteq \mbb{I}$.
Then $n_J=n_{J_2}\geq j_{\mbbm{i}_2}=n_{J_1}+1>n_{J_1}\geq j_{\mbbm{i}_1}=j_\mbbm{i}+1>j_\mbbm{i}$,
$\mbbm{i}=(n_\theta,j_\mbbm{i})\not\in J=\{(n_\theta,j) \,|\, j_\mbbm{i}+1\leq j\leq n_J\}$,
$j_{\mbbm{i}_1}+1=j_\mbbm{i}+2$, $j_{\mbbm{i}_2}+1=n_{J_1}+2$,
$n_{J_1}+2>n_{J_1}+1>j_\mbbm{i}+1>j_\mbbm{i}$,
\begin{alignat}{1}
\label{eq1a}
& J=\{(n_\theta,j) \,|\, j_\mbbm{i}+1\leq j\leq n_J\}= \\
\notag
& \phantom{J=\mbox{}}
    \{(n_\theta,j_\mbbm{i}+1)\}\cup \{(n_\theta,j) \,|\, j_\mbbm{i}+2\leq j\leq n_{J_1}\}\cup 
    \{(n_\theta,n_{J_1}+1)\}\cup \{(n_\theta,j) \,|\, n_{J_1}+2\leq j\leq n_J\}= \\
\notag
& \phantom{J=\mbox{}}
    \{(n_\theta,j_{\mbbm{i}_1})\}\cup \{(n_\theta,j) \,|\, j_{\mbbm{i}_1}+1\leq j\leq n_{J_1}\}\cup 
    \{(n_\theta,j_{\mbbm{i}_2})\}\cup \{(n_\theta,j) \,|\, j_{\mbbm{i}_2}+1\leq j\leq n_{J_2}\}= \\
\notag
& \phantom{J=\mbox{}}
    \{\mbbm{i}_1\}\cup J_1\cup \{\mbbm{i}_2\}\cup J_2; \\[1mm]
\label{eq1b}
& \{\mbbm{i}\}=\{(n_\theta,j_\mbbm{i})\}, \{\mbbm{i}_1\}=\{(n_\theta,j_{\mbbm{i}_1})\}=\{(n_\theta,j_\mbbm{i}+1)\}, \\
\notag
& J_1=\{(n_\theta,j) \,|\, j_{\mbbm{i}_1}+1\leq j\leq n_{J_1}\}=\{(n_\theta,j) \,|\, j_\mbbm{i}+2\leq j\leq n_{J_1}\}, 
  \{\mbbm{i}_2\}=\{(n_\theta,j_{\mbbm{i}_2})\}=\{(n_\theta,n_{J_1}+1)\}, \\
\notag
& J_2=\{(n_\theta,j) \,|\, j_{\mbbm{i}_2}+1\leq j\leq n_{J_2}\}=\{(n_\theta,j) \,|\, n_{J_1}+2\leq j\leq n_{J_2}\}\ \text{are pairwise disjoint}.
\end{alignat}   
In Tables \ref{tab2} and \ref{tab22}, for every form of $\theta$, a binary interpolation rule of the respective form
\begin{alignat*}{1}
& \dfrac{\tilde{p}_\mbbm{i}(\bar{x})\leftrightarrow \theta\in \mi{Form}_{{\mc L}\cup \{\tilde{p}_\mbbm{i}\}}}
        {\mi{ClPrefix}\cup \{\tilde{p}_{\mbbm{i}_1}(\bar{x})\leftrightarrow \theta_1,\tilde{p}_{\mbbm{i}_2}(\bar{x})\leftrightarrow \theta_2\}}, \\
& \mi{ClPrefix}\subseteq_{\mc F} \mi{OrdCl}_{{\mc L}\cup \{\tilde{p}_\mbbm{i},\tilde{p}_{\mbbm{i}_1},\tilde{p}_{\mbbm{i}_2}\}}, 
  \tilde{p}_{\mbbm{i}_i}(\bar{x})\leftrightarrow \theta_i\in \mi{Form}_{{\mc L}\cup \{\tilde{p}_{\mbbm{i}_i}\}}, 
\end{alignat*}
is assigned.
Note that $\tilde{p}_\mbbm{i}, \tilde{p}_{\mbbm{i}_1}, \tilde{p}_{\mbbm{i}_2}\in \tilde{\mbb{P}}$, $\mi{ar}(\tilde{p}_\mbbm{i})=\mi{ar}(\tilde{p}_{\mbbm{i}_1})=\mi{ar}(\tilde{p}_{\mbbm{i}_2})=|\bar{x}|$, 
$\tilde{\mbb{P}}\cap \mi{Pred}_{\mc L}=\emptyset$, $\tilde{p}_\mbbm{i}, \tilde{p}_{\mbbm{i}_1}, \tilde{p}_{\mbbm{i}_2}\not\in \mi{Pred}_{\mc L}$;
by (\ref{eq1b}), $\tilde{p}_\mbbm{i}$, $\tilde{p}_{\mbbm{i}_1}$, $\tilde{p}_{\mbbm{i}_2}$ are pairwise different;
$\tilde{p}_\mbbm{i}(\bar{x})\in \mi{Atom}_{{\mc L}\cup \{\tilde{p}_\mbbm{i}\}}$,
$\tilde{p}_\mbbm{i}(\bar{x})\leftrightarrow \theta\in \mi{Form}_{{\mc L}\cup \{\tilde{p}_\mbbm{i}\}}$;
for both $i$, 
$\tilde{p}_{\mbbm{i}_i}(\bar{x})\in \mi{Atom}_{{\mc L}\cup \{\tilde{p}_{\mbbm{i}_i}\}}$,
$\tilde{p}_{\mbbm{i}_i}(\bar{x})\leftrightarrow \theta_i\in \mi{Form}_{{\mc L}\cup \{\tilde{p}_{\mbbm{i}_i}\}}$;
$\mi{ClPrefix}\subseteq_{\mc F} \mi{OrdCl}_{{\mc L}\cup \{\tilde{p}_\mbbm{i},\tilde{p}_{\mbbm{i}_1},\tilde{p}_{\mbbm{i}_2}\}}$,
$\mi{preds}(\mi{ClPrefix})=\{\tilde{p}_\mbbm{i},\tilde{p}_{\mbbm{i}_1},\tilde{p}_{\mbbm{i}_2}\}$.
We denote $\text{Consequent}=\mi{ClPrefix}\cup \{\tilde{p}_{\mbbm{i}_1}(\bar{x})\leftrightarrow \theta_1,\tilde{p}_{\mbbm{i}_2}(\bar{x})\leftrightarrow \theta_2\}$.
We put 
\begin{equation*}
S=\mi{ClPrefix}\cup S_1\cup S_2\subseteq_{\mc F} \mi{OrdCl}_{{\mc L}\cup \{\tilde{p}_\mbbm{i}\}\cup \{\tilde{p}_\mbbm{j} \,|\, \mbbm{j}\in J\}}.
\end{equation*}
Note that for both $i$, $\mi{preds}(S_i)\subseteq \mi{Pred}_{\mc L}\cup \{\tilde{p}_{\mbbm{i}_i}\}\cup \{\tilde{p}_\mbbm{j} \,|\, \mbbm{j}\in J_i\}$;
$\mi{preds}(S)=\mi{preds}(\mi{ClPrefix}\cup S_1\cup S_2)=\mi{preds}(\mi{ClPrefix})\cup \mi{preds}(S_1)\cup \mi{preds}(S_2)\subseteq
               \{\tilde{p}_\mbbm{i},\tilde{p}_{\mbbm{i}_1},\tilde{p}_{\mbbm{i}_2}\}\cup \mi{Pred}_{\mc L}\cup \{\tilde{p}_{\mbbm{i}_1}\}\cup \{\tilde{p}_\mbbm{j} \,|\, \mbbm{j}\in J_1\}\cup 
               \{\tilde{p}_{\mbbm{i}_2}\}\cup \{\tilde{p}_\mbbm{j} \,|\, \mbbm{j}\in J_2\}=
               \mi{Pred}_{\mc L}\cup \{\tilde{p}_\mbbm{i}\}\cup \{\tilde{p}_\mbbm{j} \,|\, \mbbm{j}\in \{\mbbm{i}_1\}\cup J_1\cup \{\mbbm{i}_2\}\cup J_2\}\overset{\text{(\ref{eq1a})}}{=\!\!=}
               \mi{Pred}_{\mc L}\cup \{\tilde{p}_\mbbm{i}\}\cup \{\tilde{p}_\mbbm{j} \,|\, \mbbm{j}\in J\}$,
$S=\mi{ClPrefix}\cup S_1\cup S_2\subseteq_{\mc F} \mi{OrdCl}_{{\mc L}\cup \{\tilde{p}_\mbbm{i}\}\cup \{\tilde{p}_\mbbm{j} \,|\, \mbbm{j}\in J\}}$.
It can be proved that
\begin{equation}
\label{eq1c}
\mi{ClPrefix}, S_1, S_2\ \text{are pairwise disjoint}.
\end{equation}

(a,c--e) can be proved straightforwardly.

Let ${\mf A}=\big({\mc U}_{\mf A},\{f^{\mf A} \,|\, f\in \mi{Func}_{\mc L}\},\{p^{\mf A} \,|\, p\in \mi{Pred}_{{\mc L}\cup \{\tilde{p}_\mbbm{i}\}}\}\big)$ be an interpretation 
of ${\mc L}\cup \{\tilde{p}_\mbbm{i}\}$. 
Then $\mi{ar}(\tilde{p}_\mbbm{i})=\mi{ar}(\tilde{p}_{\mbbm{i}_1})=\mi{ar}(\tilde{p}_{\mbbm{i}_2})=|\bar{x}|$, 
$\tilde{p}_\mbbm{i}, \tilde{p}_{\mbbm{i}_1}, \tilde{p}_{\mbbm{i}_2}\not\in \mi{Pred}_{\mc L}$;
by (\ref{eq1b}), $\tilde{p}_\mbbm{i}$, $\tilde{p}_{\mbbm{i}_1}$, $\tilde{p}_{\mbbm{i}_2}$ are pairwise different.
We define an expansion ${\mf A}^\#=\big({\mc U}_{\mf A},\{f^{\mf A} \,|\, f\in \mi{Func}_{\mc L}\},
                                        \{p^{\mf A} \,|\, p\in \mi{Pred}_{{\mc L}\cup \{\tilde{p}_\mbbm{i}\}}\}\cup \{\tilde{p}_{\mbbm{i}_1}^{{\mf A}^\#},\tilde{p}_{\mbbm{i}_2}^{{\mf A}^\#}\}\big)$
of ${\mf A}$ to ${\mc L}\cup \{\tilde{p}_\mbbm{i},\tilde{p}_{\mbbm{i}_1},\tilde{p}_{\mbbm{i}_2}\}$ as follows:
\begin{alignat*}{1}
\tilde{p}_{\mbbm{i}_i}^{{\mf A}^\#}(u_1,\dots,u_{|\bar{x}|}) 
&= \left\{\begin{array}{ll}
          \|\theta_i\|_e^{\mf A} &\ \text{\it if there exists}\ e\in {\mc S}_{\mf A}\ \text{\it such that}\ \|\bar{x}\|_e^{\mf A}=u_1,\dots,u_{|\bar{x}|}, \\[1mm]
          0                      &\ \text{\it else};
          \end{array}
   \right. \\[1mm]
&\phantom{\mbox{}=\mbox{}}
   u_1,\dots,u_{|\bar{x}|}\in {\mc U}_{\mf A}, i=1, 2.
\end{alignat*}
Hence, ${\mc U}_{{\mf A}^\#}={\mc U}_{\mf A}$;
for both $i$, for all $e\in {\mc S}_{{\mf A}^\#}={\mc S}_{\mf A}$,
$\mi{preds}(\theta_i)\subseteq \mi{Pred}_{\mc L}$,
$\|\tilde{p}_{\mbbm{i}_i}(\bar{x})\|_e^{{\mf A}^\#}=\tilde{p}_{\mbbm{i}_i}^{{\mf A}^\#}(\|\bar{x}\|_e^{{\mf A}^\#})=\tilde{p}_{\mbbm{i}_i}^{{\mf A}^\#}(\|\bar{x}\|_e^{\mf A})=
 \|\theta_i\|_e^{\mf A}=\|\theta_i\|_e^{{\mf A}^\#|_{\mc L}}=\|\theta_i\|_e^{{\mf A}^\#}$,
\begin{alignat*}{1}
\|\tilde{p}_{\mbbm{i}_i}(\bar{x})\leftrightarrow \theta_i\|_e^{{\mf A}^\#}
&= (\|\tilde{p}_{\mbbm{i}_i}(\bar{x})\|_e^{{\mf A}^\#}\frightarrow \|\theta_i\|_e^{{\mf A}^\#})\fwedge (\|\theta_i\|_e^{{\mf A}^\#}\frightarrow \|\tilde{p}_{\mbbm{i}_i}(\bar{x})\|_e^{{\mf A}^\#})= \\
&\phantom{\mbox{}=\mbox{}}
   (\|\theta_i\|_e^{{\mf A}^\#}\frightarrow \|\theta_i\|_e^{{\mf A}^\#})\fwedge (\|\theta_i\|_e^{{\mf A}^\#}\frightarrow \|\theta_i\|_e^{{\mf A}^\#})=1,
\end{alignat*}
${\mf A}^\#\models_e \tilde{p}_{\mbbm{i}_i}(\bar{x})\leftrightarrow \theta_i$;
${\mf A}^\#\models \tilde{p}_{\mbbm{i}_i}(\bar{x})\leftrightarrow \theta_i$.

Let ${\mf A}\models \tilde{p}_\mbbm{i}(\bar{x})\leftrightarrow \theta$.
Then $\mi{preds}(\tilde{p}_\mbbm{i}(\bar{x})\leftrightarrow \theta)\subseteq \mi{Pred}_{{\mc L}\cup \{\tilde{p}_\mbbm{i}\}}$,
${\mf A}^\#|_{{\mc L}\cup \{\tilde{p}_\mbbm{i}\}}={\mf A}\models \tilde{p}_\mbbm{i}(\bar{x})\leftrightarrow \theta$;
for all $e\in {\mc S}_{{\mf A}^\#}$,
\begin{alignat*}{1}
& \|\tilde{p}_\mbbm{i}(\bar{x})\leftrightarrow \theta\|_e^{{\mf A}^\#}=1, \\
& \|\tilde{p}_\mbbm{i}(\bar{x})\leftrightarrow (\theta_1\diamond \theta_2)\|_e^{{\mf A}^\#}=1, \\
& (\|\tilde{p}_\mbbm{i}(\bar{x})\|_e^{{\mf A}^\#}\frightarrow (\|\theta_1\|_e^{{\mf A}^\#}\fdiamond \|\theta_2\|_e^{{\mf A}^\#}))\fwedge 
  ((\|\theta_1\|_e^{{\mf A}^\#}\fdiamond \|\theta_2\|_e^{{\mf A}^\#})\frightarrow \|\tilde{p}_\mbbm{i}(\bar{x})\|_e^{{\mf A}^\#})=1, \\
& \|\tilde{p}_\mbbm{i}(\bar{x})\|_e^{{\mf A}^\#}\frightarrow (\|\theta_1\|_e^{{\mf A}^\#}\fdiamond \|\theta_2\|_e^{{\mf A}^\#})=1,\ 
  (\|\theta_1\|_e^{{\mf A}^\#}\fdiamond \|\theta_2\|_e^{{\mf A}^\#})\frightarrow \|\tilde{p}_\mbbm{i}(\bar{x})\|_e^{{\mf A}^\#}=1, \\
& \|\tilde{p}_\mbbm{i}(\bar{x})\|_e^{{\mf A}^\#}\leq \|\theta_1\|_e^{{\mf A}^\#}\fdiamond \|\theta_2\|_e^{{\mf A}^\#},\ 
  \|\theta_1\|_e^{{\mf A}^\#}\fdiamond \|\theta_2\|_e^{{\mf A}^\#}\leq \|\tilde{p}_\mbbm{i}(\bar{x})\|_e^{{\mf A}^\#}, \\
& \|\tilde{p}_\mbbm{i}(\bar{x})\|_e^{{\mf A}^\#}=\|\theta_1\|_e^{{\mf A}^\#}\fdiamond \|\theta_2\|_e^{{\mf A}^\#}, \\
& \|\tilde{p}_\mbbm{i}(\bar{x})\|_e^{{\mf A}^\#}=\|\tilde{p}_{\mbbm{i}_1}(\bar{x})\|_e^{{\mf A}^\#}\fdiamond \|\tilde{p}_{\mbbm{i}_2}(\bar{x})\|_e^{{\mf A}^\#};
\end{alignat*}
concerning Tables \ref{tab2} and \ref{tab22}, for every form of $\theta$, 
for all $C\in \mi{ClPrefix}$, 
${\mf A}^\#\models_e C$; 
${\mf A}^\#\models C$;
${\mf A}^\#\models \mi{ClPrefix}$;
for both $i$, 
${\mf A}^\#\models \tilde{p}_{\mbbm{i}_i}(\bar{x})\leftrightarrow \theta_i$,
$\mi{preds}(\tilde{p}_{\mbbm{i}_i}(\bar{x})\leftrightarrow \theta_i)\subseteq \mi{Pred}_{{\mc L}\cup \{\tilde{p}_{\mbbm{i}_i}\}}$,
${\mf A}^\#|_{{\mc L}\cup \{\tilde{p}_{\mbbm{i}_i}\}}\models \tilde{p}_{\mbbm{i}_i}(\bar{x})\leftrightarrow \theta_i$; 
by the induction hypothesis (b) for $\theta_i$, ${\mf A}^\#|_{{\mc L}\cup \{\tilde{p}_{\mbbm{i}_i}\}}$, $\tilde{p}_{\mbbm{i}_i}$, $J_i$, and $S_i$, 
there exists an interpretation ${\mf A}_i$ of ${\mc L}\cup \{\tilde{p}_{\mbbm{i}_i}\}\cup \{\tilde{p}_\mbbm{j} \,|\, \mbbm{j}\in J_i\}$ satisfying 
${\mf A}_i\models S_i$, ${\mf A}_i|_{{\mc L}\cup \{\tilde{p}_{\mbbm{i}_i}\}}={\mf A}^\#|_{{\mc L}\cup \{\tilde{p}_{\mbbm{i}_i}\}}$;
$\tilde{p}_\mbbm{i}, \tilde{p}_{\mbbm{i}_1}, \tilde{p}_{\mbbm{i}_2}\not\in \mi{Pred}_{\mc L}$,
$\{\tilde{p}_\mbbm{j} \,|\, \mbbm{j}\in J_1\}, \{\tilde{p}_\mbbm{j} \,|\, \mbbm{j}\in J_2\}\subseteq \tilde{\mbb{P}}$,
$(\{\tilde{p}_\mbbm{j} \,|\, \mbbm{j}\in J_1\}\cup \{\tilde{p}_\mbbm{j} \,|\, \mbbm{j}\in J_2\})\cap \mi{Pred}_{\mc L}=\tilde{\mbb{P}}\cap \mi{Pred}_{\mc L}=\emptyset$;
by (\ref{eq1b}), $\{\tilde{p}_\mbbm{i}\}$, $\{\tilde{p}_{\mbbm{i}_1}\}$, $\{\tilde{p}_\mbbm{j} \,|\, \mbbm{j}\in J_1\}$, $\{\tilde{p}_{\mbbm{i}_2}\}$, $\{\tilde{p}_\mbbm{j} \,|\, \mbbm{j}\in J_2\}$ are pairwise disjoint.
We define an expansion 
\begin{alignat*}{1}
{\mf A}'
&= \big({\mc U}_{\mf A},\{f^{\mf A} \,|\, f\in \mi{Func}_{\mc L}\},
        \{p^{\mf A} \,|\, p\in \mi{Pred}_{{\mc L}\cup \{\tilde{p}_\mbbm{i}\}}\}\cup \\
&\phantom{\mbox{}=\big({\mc U}_{\mf A},\{f^{\mf A} \,|\, f\in \mi{Func}_{\mc L}\},\mbox{}}
        \{\tilde{p}_\mbbm{j}^{{\mf A}_1} \,|\, \mbbm{j}\in \{\mbbm{i}_1\}\cup J_1\}\cup \{\tilde{p}_\mbbm{j}^{{\mf A}_2} \,|\, \mbbm{j}\in \{\mbbm{i}_2\}\cup J_2\}\big)
\end{alignat*}
of ${\mf A}$ to ${\mc L}\cup \{\tilde{p}_\mbbm{i}\}\cup \{\tilde{p}_\mbbm{j} \,|\, \mbbm{j}\in J\overset{\text{(\ref{eq1a})}}{=\!\!=} \{\mbbm{i}_1\}\cup J_1\cup \{\mbbm{i}_2\}\cup J_2\}$.
We get that
${\mf A}^\#|_{\mc L}={\mf A}|_{\mc L}$;
for both $i$, 
${\mf A}_i|_{{\mc L}\cup \{\tilde{p}_{\mbbm{i}_i}\}}={\mf A}^\#|_{{\mc L}\cup \{\tilde{p}_{\mbbm{i}_i}\}}$,
${\mc U}_{{\mf A}_i}={\mc U}_{{\mf A}^\#}$;
$\mi{preds}(\mi{ClPrefix})=\{\tilde{p}_\mbbm{i},\tilde{p}_{\mbbm{i}_1},\tilde{p}_{\mbbm{i}_2}\}$,
\begin{alignat*}{1}
& {\mf A}'|_{{\mc L}\cup \{\tilde{p}_\mbbm{i},\tilde{p}_{\mbbm{i}_1},\tilde{p}_{\mbbm{i}_2}\}}= \\
& \big({\mc U}_{\mf A},\{f^{\mf A} \,|\, f\in \mi{Func}_{\mc L}\},\{p^{\mf A} \,|\, p\in \mi{Pred}_{{\mc L}\cup \{\tilde{p}_\mbbm{i}\}}\}\cup 
       \{\tilde{p}_{\mbbm{i}_1}^{{\mf A}_1},\tilde{p}_{\mbbm{i}_2}^{{\mf A}_2}\}\big)= \\
& \big({\mc U}_{\mf A},\{f^{\mf A} \,|\, f\in \mi{Func}_{\mc L}\},\{p^{\mf A} \,|\, p\in \mi{Pred}_{{\mc L}\cup \{\tilde{p}_\mbbm{i}\}}\}\cup
       \{\tilde{p}_{\mbbm{i}_1}^{{\mf A}^\#},\tilde{p}_{\mbbm{i}_2}^{{\mf A}^\#}\}\big)= \\
& {\mf A}^\#\models \mi{ClPrefix};
\end{alignat*}
for both $i$, 
$\mi{preds}(S_i)\subseteq \mi{Pred}_{{\mc L}\cup \{\tilde{p}_{\mbbm{i}_i}\}\cup \{\tilde{p}_\mbbm{j} \,|\, \mbbm{j}\in J_i\}}$,
\begin{alignat*}{1}
& {\mf A}'|_{{\mc L}\cup \{\tilde{p}_{\mbbm{i}_i}\}\cup \{\tilde{p}_\mbbm{j} \,|\, \mbbm{j}\in J_i\}}= \\
& \big({\mc U}_{\mf A},\{f^{\mf A} \,|\, f\in \mi{Func}_{\mc L}\},\{p^{\mf A} \,|\, p\in \mi{Pred}_{\mc L}\}\cup \{\tilde{p}_\mbbm{j}^{{\mf A}_i} \,|\, \mbbm{j}\in \{\mbbm{i}_i\}\cup J_i\}\big)= \\
& \big({\mc U}_{{\mf A}^\#},\{f^{{\mf A}^\#} \,|\, f\in \mi{Func}_{\mc L}\},\{p^{{\mf A}^\#} \,|\, p\in \mi{Pred}_{\mc L}\}\cup \{\tilde{p}_\mbbm{j}^{{\mf A}_i} \,|\, \mbbm{j}\in \{\mbbm{i}_i\}\cup J_i\}\big)= \\
& \big({\mc U}_{{\mf A}_i},\{f^{{\mf A}_i} \,|\, f\in \mi{Func}_{\mc L}\},\{p^{{\mf A}_i} \,|\, p\in \mi{Pred}_{\mc L}\}\cup \{\tilde{p}_\mbbm{j}^{{\mf A}_i} \,|\, \mbbm{j}\in \{\mbbm{i}_i\}\cup J_i\}\big)= \\
& {\mf A}_i\models S_i;
\end{alignat*}
${\mf A}'\models S=\mi{ClPrefix}\cup S_1\cup S_2$, 
${\mf A}'|_{{\mc L}\cup \{\tilde{p}_\mbbm{i}\}}={\mf A}$.

Let ${\mf A}'$ be an interpretation of ${\mc L}\cup \{\tilde{p}_\mbbm{i}\}\cup \{\tilde{p}_\mbbm{j} \,|\, \mbbm{j}\in J\overset{\text{(\ref{eq1a})}}{=\!\!=}
                                                                                                                      \{\mbbm{i}_1\}\cup J_1\cup \{\mbbm{i}_2\}\cup J_2\}$ such that 
${\mf A}'\models S$.
Then $\mi{ClPrefix}, S_1, S_2\subseteq S$, ${\mf A}'\models \mi{ClPrefix}$; 
for both $i$, 
${\mf A}'\models S_i$,
$\mi{preds}(S_i)\subseteq \mi{Pred}_{{\mc L}\cup \{\tilde{p}_{\mbbm{i}_i}\}\cup \{\tilde{p}_\mbbm{j} \,|\, \mbbm{j}\in J_i\}}$,
${\mf A}'|_{{\mc L}\cup \{\tilde{p}_{\mbbm{i}_i}\}\cup \{\tilde{p}_\mbbm{j} \,|\, \mbbm{j}\in J_i\}}\models S_i$;
by the induction hypothesis (b) for $\theta_i$, $\tilde{p}_{\mbbm{i}_i}$, ${\mf A}'|_{{\mc L}\cup \{\tilde{p}_{\mbbm{i}_i}\}\cup \{\tilde{p}_\mbbm{j} \,|\, \mbbm{j}\in J_i\}}$, $J_i$, and $S_i$,
there exists an interpretation ${\mf A}_i$ of ${\mc L}\cup \{\tilde{p}_{\mbbm{i}_i}\}$ satisfying 
${\mf A}_i\models \tilde{p}_{\mbbm{i}_i}(\bar{x})\leftrightarrow \theta_i$, ${\mf A}_i={\mf A}'|_{{\mc L}\cup \{\tilde{p}_{\mbbm{i}_i}\}}$;
$\mi{preds}(\tilde{p}_{\mbbm{i}_i}(\bar{x})\leftrightarrow \theta_i)\subseteq \mi{Pred}_{{\mc L}\cup \{\tilde{p}_{\mbbm{i}_i}\}}$,
${\mf A}'|_{{\mc L}\cup \{\tilde{p}_{\mbbm{i}_i}\}}={\mf A}_i\models \tilde{p}_{\mbbm{i}_i}(\bar{x})\leftrightarrow \theta_i$;
for all $e\in {\mc S}_{{\mf A}'}$,
\begin{alignat*}{1}
& \|\tilde{p}_{\mbbm{i}_i}(\bar{x})\leftrightarrow \theta_i\|_e^{{\mf A}'}=1, \\
& (\|\tilde{p}_{\mbbm{i}_i}(\bar{x})\|_e^{{\mf A}'}\frightarrow \|\theta_i\|_e^{{\mf A}'})\fwedge (\|\theta_i\|_e^{{\mf A}'}\frightarrow \|\tilde{p}_{\mbbm{i}_i}(\bar{x})\|_e^{{\mf A}'})=1, \\
& \|\tilde{p}_{\mbbm{i}_i}(\bar{x})\|_e^{{\mf A}'}\frightarrow \|\theta_i\|_e^{{\mf A}'}=1,\ \|\theta_i\|_e^{{\mf A}'}\frightarrow \|\tilde{p}_{\mbbm{i}_i}(\bar{x})\|_e^{{\mf A}'}=1, \\
& \|\tilde{p}_{\mbbm{i}_i}(\bar{x})\|_e^{{\mf A}'}\leq \|\theta_i\|_e^{{\mf A}'},\ \|\theta_i\|_e^{{\mf A}'}\leq \|\tilde{p}_{\mbbm{i}_i}(\bar{x})\|_e^{{\mf A}'}, \\
& \|\tilde{p}_{\mbbm{i}_i}(\bar{x})\|_e^{{\mf A}'}=\|\theta_i\|_e^{{\mf A}'};  
\end{alignat*}
concerning Tables \ref{tab2} and \ref{tab22}, for every form of $\theta$, 
\begin{alignat*}{1}
& \|\tilde{p}_\mbbm{i}(\bar{x})\|_e^{{\mf A}'}=\|\tilde{p}_{\mbbm{i}_1}(\bar{x})\|_e^{{\mf A}'}\fdiamond \|\tilde{p}_{\mbbm{i}_2}(\bar{x})\|_e^{{\mf A}'}, \\
& \|\tilde{p}_\mbbm{i}(\bar{x})\|_e^{{\mf A}'}=\|\theta_1\|_e^{{\mf A}'}\fdiamond \|\theta_2\|_e^{{\mf A}'}, \\
& \|\tilde{p}_\mbbm{i}(\bar{x})\|_e^{{\mf A}'}\leq \|\theta_1\|_e^{{\mf A}'}\fdiamond \|\theta_2\|_e^{{\mf A}'},\ 
  \|\theta_1\|_e^{{\mf A}'}\fdiamond \|\theta_2\|_e^{{\mf A}'}\leq \|\tilde{p}_\mbbm{i}(\bar{x})\|_e^{{\mf A}'}, \\
& \|\tilde{p}_\mbbm{i}(\bar{x})\|_e^{{\mf A}'}\frightarrow (\|\theta_1\|_e^{{\mf A}'}\fdiamond \|\theta_2\|_e^{{\mf A}'})=1,\ 
  (\|\theta_1\|_e^{{\mf A}'}\fdiamond \|\theta_2\|_e^{{\mf A}'})\frightarrow \|\tilde{p}_\mbbm{i}(\bar{x})\|_e^{{\mf A}'}=1, \\
& (\|\tilde{p}_\mbbm{i}(\bar{x})\|_e^{{\mf A}'}\frightarrow (\|\theta_1\|_e^{{\mf A}'}\fdiamond \|\theta_2\|_e^{{\mf A}'}))\fwedge 
  ((\|\theta_1\|_e^{{\mf A}'}\fdiamond \|\theta_2\|_e^{{\mf A}'})\frightarrow \|\tilde{p}_\mbbm{i}(\bar{x})\|_e^{{\mf A}'})=1, \\
& \|\tilde{p}_\mbbm{i}(\bar{x})\leftrightarrow (\theta_1\diamond \theta_2)\|_e^{{\mf A}'}=1, \\
& \|\tilde{p}_\mbbm{i}(\bar{x})\leftrightarrow \theta\|_e^{{\mf A}'}=1,
\end{alignat*}
${\mf A}'\models_e \tilde{p}_\mbbm{i}(\bar{x})\leftrightarrow \theta$;
${\mf A}'\models \tilde{p}_\mbbm{i}(\bar{x})\leftrightarrow \theta$.
We put ${\mf A}={\mf A}'|_{{\mc L}\cup \{\tilde{p}_\mbbm{i}\}}$.
Hence, ${\mf A}'\models \tilde{p}_\mbbm{i}(\bar{x})\leftrightarrow \theta$,
$\mi{preds}(\tilde{p}_\mbbm{i}(\bar{x})\leftrightarrow \theta)\subseteq \mi{Pred}_{{\mc L}\cup \{\tilde{p}_\mbbm{i}\}}$,
${\mf A}\models \tilde{p}_\mbbm{i}(\bar{x})\leftrightarrow \theta$, ${\mf A}={\mf A}'|_{{\mc L}\cup \{\tilde{p}_\mbbm{i}\}}$;
(b) holds.

Case 2.2 (the unary interpolation case):
Either $\theta=\theta_1\rightarrow \gz$ or $\theta=\theta_1\geql \gz$ or $\theta=\theta_1\geql \gu$ or $\theta=\gz\gle \theta_1$ or $\theta=\theta_1\gle \gu$ 
or $\theta=Q x\, \theta_1$, $\theta_1\in \mi{Form}_{\mc L}-(\{\gz,\gu\}\cup \overline{C}_{\mc L})$, $Q\in \{\forall,\exists\}$, $x\in \mi{Var}_{\mc L}$.
The proof is a straightforward simplification of Case 2.1.

So, in all Cases 1, 2.1, and 2.2, (a--e) hold.
The induction is completed.
\qed
\end{proof}

\subsection{Case 2.2 (the unary interpolation case) of Lemma \ref{le11}}
\label{S7.1b}

\begin{proof}
Either $\theta=\theta_1\rightarrow \gz$ or $\theta=\theta_1\geql \gz$ or $\theta=\theta_1\geql \gu$ or $\theta=\gz\gle \theta_1$ or $\theta=\theta_1\gle \gu$ 
or $\theta=Q x\, \theta_1$, $\theta_1\in \mi{Form}_{\mc L}-(\{\gz,\gu\}\cup \overline{C}_{\mc L})$, $Q\in \{\forall,\exists\}$, $x\in \mi{Var}_{\mc L}$.
We have that (c,d) of Lemma \ref{le111} hold for $\theta$, $\mi{vars}(\theta)\subseteq \mi{vars}(\bar{x})$. 
Then (c,d) of Lemma \ref{le111} hold for $\theta_1$;
$\mi{vars}(\theta_1)\subseteq \mi{vars}(\theta)\subseteq \mi{vars}(\bar{x})$.
We put $j_{\mbbm{i}_1}=j_\mbbm{i}+1$ and $\mbbm{i}_1=(n_\theta,j_{\mbbm{i}_1})\in \{(n_\theta,j) \,|\, j\in \mbb{N}\}\subseteq \mbb{I}$. 
Hence, $\tilde{p}_{\mbbm{i}_1}\in \tilde{\mbb{P}}$.
We put $\mi{ar}(\tilde{p}_{\mbbm{i}_1})=|\bar{x}|$.
Then, by the induction hypothesis for $j_{\mbbm{i}_1}$, $\theta_1$, $\mbbm{i}_1$, and $\tilde{p}_{\mbbm{i}_1}$,
there exist $n_{J_1}\geq j_{\mbbm{i}_1}$, $J_1=\{(n_\theta,j) \,|\, j_{\mbbm{i}_1}+1\leq j\leq n_{J_1}\}\subseteq \{(n_\theta,j) \,|\, j\in \mbb{N}\}\subseteq \mbb{I}$, $\mbbm{i}_1\not\in J_1$,
$S_1\subseteq_{\mc F} \mi{OrdCl}_{{\mc L}\cup \{\tilde{p}_{\mbbm{i}_1}\}\cup \{\tilde{p}_\mbbm{j} \,|\, \mbbm{j}\in J_1\}}$ satisfying that
(a--e) hold for $J_1$, $\theta_1$, $\tilde{p}_{\mbbm{i}_1}$, and $S_1$.
We put $n_J=n_{J_1}$ and $J=\{(n_\theta,j) \,|\, j_\mbbm{i}+1\leq j\leq n_J\}\subseteq \{(n_\theta,j) \,|\, j\in \mbb{N}\}\subseteq \mbb{I}$.
Then $n_J=n_{J_1}\geq j_{\mbbm{i}_1}=j_\mbbm{i}+1>j_\mbbm{i}$,
$\mbbm{i}=(n_\theta,j_\mbbm{i})\not\in J=\{(n_\theta,j) \,|\, j_\mbbm{i}+1\leq j\leq n_J\}$,
$j_{\mbbm{i}_1}+1=j_\mbbm{i}+2$,
\begin{alignat}{1}
\label{eq1f}
& J=\{(n_\theta,j) \,|\, j_\mbbm{i}+1\leq j\leq n_J\}=\{(n_\theta,j_\mbbm{i}+1)\}\cup \{(n_\theta,j) \,|\, j_\mbbm{i}+2\leq j\leq n_J\}= \\
\notag
& \phantom{J=\mbox{}}
  \{(n_\theta,j_{\mbbm{i}_1})\}\cup \{(n_\theta,j) \,|\, j_{\mbbm{i}_1}+1\leq j\leq n_{J_1}\}=\{\mbbm{i}_1\}\cup J_1; \\[1mm]
\label{eq1g}
& \{\mbbm{i}\}=\{(n_\theta,j_\mbbm{i})\}, \{\mbbm{i}_1\}=\{(n_\theta,j_{\mbbm{i}_1})\}=\{(n_\theta,j_\mbbm{i}+1)\}, \\
\notag
& J_1=\{(n_\theta,j) \,|\, j_{\mbbm{i}_1}+1\leq j\leq n_{J_1}\}=\{(n_\theta,j) \,|\, j_\mbbm{i}+2\leq j\leq n_{J_1}\}\ \text{are pairwise disjoint}.
\end{alignat}   
In Table \ref{tab3}, for every form of $\theta$, a unary interpolation rule of the respective form
\begin{alignat*}{1}
& \dfrac{\tilde{p}_\mbbm{i}(\bar{x})\leftrightarrow \theta\in \mi{Form}_{{\mc L}\cup \{\tilde{p}_\mbbm{i}\}}}
        {\mi{ClPrefix}\cup \{\tilde{p}_{\mbbm{i}_1}(\bar{x})\leftrightarrow \theta_1\}}, \\
& \mi{ClPrefix}\subseteq_{\mc F} \mi{OrdCl}_{{\mc L}\cup \{\tilde{p}_\mbbm{i},\tilde{p}_{\mbbm{i}_1}\}}, 
  \tilde{p}_{\mbbm{i}_1}(\bar{x})\leftrightarrow \theta_1\in \mi{Form}_{{\mc L}\cup \{\tilde{p}_{\mbbm{i}_1}\}},
\end{alignat*}
is assigned.
Note that $\tilde{p}_\mbbm{i}, \tilde{p}_{\mbbm{i}_1}\in \tilde{\mbb{P}}$, $\mi{ar}(\tilde{p}_\mbbm{i})=\mi{ar}(\tilde{p}_{\mbbm{i}_1})=|\bar{x}|$, 
$\tilde{\mbb{P}}\cap \mi{Pred}_{\mc L}=\emptyset$, $\tilde{p}_\mbbm{i}, \tilde{p}_{\mbbm{i}_1}\not\in \mi{Pred}_{\mc L}$;
by (\ref{eq1g}), $\tilde{p}_\mbbm{i}$ and $\tilde{p}_{\mbbm{i}_1}$ are different;
$\tilde{p}_\mbbm{i}(\bar{x})\in \mi{Atom}_{{\mc L}\cup \{\tilde{p}_\mbbm{i}\}}$,
$\tilde{p}_\mbbm{i}(\bar{x})\leftrightarrow \theta\in \mi{Form}_{{\mc L}\cup \{\tilde{p}_\mbbm{i}\}}$;
$\tilde{p}_{\mbbm{i}_1}(\bar{x})\in \mi{Atom}_{{\mc L}\cup \{\tilde{p}_{\mbbm{i}_1}\}}$,
$\tilde{p}_{\mbbm{i}_1}(\bar{x})\leftrightarrow \theta_1\in \mi{Form}_{{\mc L}\cup \{\tilde{p}_{\mbbm{i}_1}\}}$;
$\mi{ClPrefix}\subseteq_{\mc F} \mi{OrdCl}_{{\mc L}\cup \{\tilde{p}_\mbbm{i},\tilde{p}_{\mbbm{i}_1}\}}$,
$\mi{preds}(\mi{ClPrefix})=\{\tilde{p}_\mbbm{i},\tilde{p}_{\mbbm{i}_1}\}$.
We denote $\text{Consequent}=\mi{ClPrefix}\cup \{\tilde{p}_{\mbbm{i}_1}(\bar{x})\leftrightarrow \theta_1\}$.
We put
\begin{equation*} 
S=\mi{ClPrefix}\cup S_1\subseteq_{\mc F} \mi{OrdCl}_{{\mc L}\cup \{\tilde{p}_\mbbm{i}\}\cup \{\tilde{p}_\mbbm{j} \,|\, \mbbm{j}\in J\}}.
\end{equation*}
Note that $\mi{preds}(S_1)\subseteq \mi{Pred}_{\mc L}\cup \{\tilde{p}_{\mbbm{i}_1}\}\cup \{\tilde{p}_\mbbm{j} \,|\, \mbbm{j}\in J_1\}$,
$\mi{preds}(S)=\mi{preds}(\mi{ClPrefix}\cup S_1)=\mi{preds}(\mi{ClPrefix})\cup \mi{preds}(S_1)\subseteq
               \{\tilde{p}_\mbbm{i},\tilde{p}_{\mbbm{i}_1}\}\cup \mi{Pred}_{\mc L}\cup \{\tilde{p}_{\mbbm{i}_1}\}\cup \{\tilde{p}_\mbbm{j} \,|\, \mbbm{j}\in J_1\}=
               \mi{Pred}_{\mc L}\cup \{\tilde{p}_\mbbm{i}\}\cup \{\tilde{p}_\mbbm{j} \,|\, \mbbm{j}\in \{\mbbm{i}_1\}\cup J_1\}\overset{\text{(\ref{eq1f})}}{=\!\!=}
               \mi{Pred}_{\mc L}\cup \{\tilde{p}_\mbbm{i}\}\cup \{\tilde{p}_\mbbm{j} \,|\, \mbbm{j}\in J\}$,
$S=\mi{ClPrefix}\cup S_1\subseteq_{\mc F} \mi{OrdCl}_{{\mc L}\cup \{\tilde{p}_\mbbm{i}\}\cup \{\tilde{p}_\mbbm{j} \,|\, \mbbm{j}\in J\}}$.
It can be proved that
\begin{equation}
\label{eq1h}
\mi{ClPrefix}\cap S_1=\emptyset.
\end{equation}

(a,c--e) can be proved straightforwardly.

Let ${\mf A}=\big({\mc U}_{\mf A},\{f^{\mf A} \,|\, f\in \mi{Func}_{\mc L}\},\{p^{\mf A} \,|\, p\in \mi{Pred}_{{\mc L}\cup \{\tilde{p}_\mbbm{i}\}}\}\big)$ be an interpretation 
of ${\mc L}\cup \{\tilde{p}_\mbbm{i}\}$. 
Then $\mi{ar}(\tilde{p}_\mbbm{i})=\mi{ar}(\tilde{p}_{\mbbm{i}_1})=|\bar{x}|$, 
$\tilde{p}_\mbbm{i}, \tilde{p}_{\mbbm{i}_1}\not\in \mi{Pred}_{\mc L}$;
by (\ref{eq1g}), $\tilde{p}_\mbbm{i}$ and $\tilde{p}_{\mbbm{i}_1}$ are different.
We define an expansion ${\mf A}^\#=\big({\mc U}_{\mf A},\{f^{\mf A} \,|\, f\in \mi{Func}_{\mc L}\},
                                                        \{p^{\mf A} \,|\, p\in \mi{Pred}_{{\mc L}\cup \{\tilde{p}_\mbbm{i}\}}\}\cup \{\tilde{p}_{\mbbm{i}_1}^{{\mf A}^\#}\}\big)$
of ${\mf A}$ to ${\mc L}\cup \{\tilde{p}_\mbbm{i},\tilde{p}_{\mbbm{i}_1}\}$ as follows:
\begin{alignat*}{1}
\tilde{p}_{\mbbm{i}_1}^{{\mf A}^\#}(u_1,\dots,u_{|\bar{x}|}) 
&= \left\{\begin{array}{ll}
          \|\theta_1\|_e^{\mf A} &\ \text{\it if there exists}\ e\in {\mc S}_{\mf A}\ \text{\it such that}\ \|\bar{x}\|_e^{\mf A}=u_1,\dots,u_{|\bar{x}|}, \\[1mm]
          0                      &\ \text{\it else};
          \end{array}
   \right. \\[1mm]
&\phantom{\mbox{}=\mbox{}}
   u_1,\dots,u_{|\bar{x}|}\in {\mc U}_{\mf A}.
\end{alignat*}
Hence, ${\mc U}_{{\mf A}^\#}={\mc U}_{\mf A}$;
for all $e\in {\mc S}_{{\mf A}^\#}={\mc S}_{\mf A}$,
$\mi{preds}(\theta_1)\subseteq \mi{Pred}_{\mc L}$,
$\|\tilde{p}_{\mbbm{i}_1}(\bar{x})\|_e^{{\mf A}^\#}=\tilde{p}_{\mbbm{i}_1}^{{\mf A}^\#}(\|\bar{x}\|_e^{{\mf A}^\#})=\tilde{p}_{\mbbm{i}_1}^{{\mf A}^\#}(\|\bar{x}\|_e^{\mf A})=
 \|\theta_1\|_e^{\mf A}=\|\theta_1\|_e^{{\mf A}^\#|_{\mc L}}=\|\theta_1\|_e^{{\mf A}^\#}$,
\begin{alignat*}{1}
\|\tilde{p}_{\mbbm{i}_1}(\bar{x})\leftrightarrow \theta_1\|_e^{{\mf A}^\#}
&= (\|\tilde{p}_{\mbbm{i}_1}(\bar{x})\|_e^{{\mf A}^\#}\frightarrow \|\theta_1\|_e^{{\mf A}^\#})\fwedge (\|\theta_1\|_e^{{\mf A}^\#}\frightarrow \|\tilde{p}_{\mbbm{i}_1}(\bar{x})\|_e^{{\mf A}^\#})= \\
&\phantom{\mbox{}=\mbox{}}
   (\|\theta_1\|_e^{{\mf A}^\#}\frightarrow \|\theta_1\|_e^{{\mf A}^\#})\fwedge (\|\theta_1\|_e^{{\mf A}^\#}\frightarrow \|\theta_1\|_e^{{\mf A}^\#})=1,
\end{alignat*}
${\mf A}^\#\models_e \tilde{p}_{\mbbm{i}_1}(\bar{x})\leftrightarrow \theta_1$;
${\mf A}^\#\models \tilde{p}_{\mbbm{i}_1}(\bar{x})\leftrightarrow \theta_1$.

Let ${\mf A}\models \tilde{p}_\mbbm{i}(\bar{x})\leftrightarrow \theta$.
Then $\mi{preds}(\tilde{p}_\mbbm{i}(\bar{x})\leftrightarrow \theta)\subseteq \mi{Pred}_{{\mc L}\cup \{\tilde{p}_\mbbm{i}\}}$,
${\mf A}^\#|_{{\mc L}\cup \{\tilde{p}_\mbbm{i}\}}={\mf A}\models \tilde{p}_\mbbm{i}(\bar{x})\leftrightarrow \theta$;
for all $e\in {\mc S}_{{\mf A}^\#}$,
\begin{alignat*}{1}
& \|\tilde{p}_\mbbm{i}(\bar{x})\leftrightarrow \theta\|_e^{{\mf A}^\#}=1, \\[1mm]
& \text{either}\ \|\tilde{p}_\mbbm{i}(\bar{x})\leftrightarrow (\theta_1\rightarrow \gz)\|_e^{{\mf A}^\#}=1\ \text{or} \\ 
&                \|\tilde{p}_\mbbm{i}(\bar{x})\leftrightarrow (\theta_1\geql \gz)\|_e^{{\mf A}^\#}=1\ \text{or}\
                 \|\tilde{p}_\mbbm{i}(\bar{x})\leftrightarrow (\theta_1\geql \gu)\|_e^{{\mf A}^\#}=1\ \text{or} \\
&                \|\tilde{p}_\mbbm{i}(\bar{x})\leftrightarrow (\gz\gle \theta_1)\|_e^{{\mf A}^\#}=1\ \text{or}\
                 \|\tilde{p}_\mbbm{i}(\bar{x})\leftrightarrow (\theta_1\gle \gu)\|_e^{{\mf A}^\#}=1,\ \text{or} \\ 
&                \|\tilde{p}_\mbbm{i}(\bar{x})\leftrightarrow (\forall x\, \theta_1)\|_e^{{\mf A}^\#}=1\ \text{or}\
                 \|\tilde{p}_\mbbm{i}(\bar{x})\leftrightarrow (\exists x\, \theta_1)\|_e^{{\mf A}^\#}=1, \\[1mm] 
& \text{either}\ (\|\tilde{p}_\mbbm{i}(\bar{x})\|_e^{{\mf A}^\#}\frightarrow (\|\theta_1\|_e^{{\mf A}^\#}\frightarrow 0))\fwedge 
                 ((\|\theta_1\|_e^{{\mf A}^\#}\frightarrow 0)\frightarrow \|\tilde{p}_\mbbm{i}(\bar{x})\|_e^{{\mf A}^\#})=1\ \text{or} \\
&                (\|\tilde{p}_\mbbm{i}(\bar{x})\|_e^{{\mf A}^\#}\frightarrow (\|\theta_1\|_e^{{\mf A}^\#}\feql 0))\fwedge 
                 ((\|\theta_1\|_e^{{\mf A}^\#}\feql 0)\frightarrow \|\tilde{p}_\mbbm{i}(\bar{x})\|_e^{{\mf A}^\#})=1\ \text{or} \\
&                (\|\tilde{p}_\mbbm{i}(\bar{x})\|_e^{{\mf A}^\#}\frightarrow (\|\theta_1\|_e^{{\mf A}^\#}\feql 1))\fwedge 
                 ((\|\theta_1\|_e^{{\mf A}^\#}\feql 1)\frightarrow \|\tilde{p}_\mbbm{i}(\bar{x})\|_e^{{\mf A}^\#})=1\ \text{or} \\
&                (\|\tilde{p}_\mbbm{i}(\bar{x})\|_e^{{\mf A}^\#}\frightarrow (0\fle \|\theta_1\|_e^{{\mf A}^\#}))\fwedge 
                 ((0\fle \|\theta_1\|_e^{{\mf A}^\#})\frightarrow \|\tilde{p}_\mbbm{i}(\bar{x})\|_e^{{\mf A}^\#})=1\ \text{or} \\
&                (\|\tilde{p}_\mbbm{i}(\bar{x})\|_e^{{\mf A}^\#}\frightarrow (\|\theta_1\|_e^{{\mf A}^\#}\fle 1))\fwedge 
                 ((\|\theta_1\|_e^{{\mf A}^\#}\fle 1)\frightarrow \|\tilde{p}_\mbbm{i}(\bar{x})\|_e^{{\mf A}^\#})=1\ \text{or} \\ 
&                (\|\tilde{p}_\mbbm{i}(\bar{x})\|_e^{{\mf A}^\#}\frightarrow (\bigfwedge_{u\in {\mc U}_{{\mf A}^\#}} \|\theta_1\|_{e[x/u]}^{{\mf A}^\#}))\fwedge
                 ((\bigfwedge_{u\in {\mc U}_{{\mf A}^\#}} \|\theta_1\|_{e[x/u]}^{{\mf A}^\#})\frightarrow \|\tilde{p}_\mbbm{i}(\bar{x})\|_e^{{\mf A}^\#})=1\ \text{or} \\ 
&                (\|\tilde{p}_\mbbm{i}(\bar{x})\|_e^{{\mf A}^\#}\frightarrow (\bigfvee_{u\in {\mc U}_{{\mf A}^\#}} \|\theta_1\|_{e[x/u]}^{{\mf A}^\#}))\fwedge
                 ((\bigfvee_{u\in {\mc U}_{{\mf A}^\#}} \|\theta_1\|_{e[x/u]}^{{\mf A}^\#})\frightarrow \|\tilde{p}_\mbbm{i}(\bar{x})\|_e^{{\mf A}^\#})=1, \\[1mm]
& \text{either}\ \|\tilde{p}_\mbbm{i}(\bar{x})\|_e^{{\mf A}^\#}\leq \|\theta_1\|_e^{{\mf A}^\#}\frightarrow 0,\ \|\theta_1\|_e^{{\mf A}^\#}\frightarrow 0\leq \|\tilde{p}_\mbbm{i}(\bar{x})\|_e^{{\mf A}^\#}\ \text{or} \\
&                \|\tilde{p}_\mbbm{i}(\bar{x})\|_e^{{\mf A}^\#}\leq \|\theta_1\|_e^{{\mf A}^\#}\feql 0,\ \|\theta_1\|_e^{{\mf A}^\#}\feql 0\leq \|\tilde{p}_\mbbm{i}(\bar{x})\|_e^{{\mf A}^\#}\ \text{or} \\
&                \|\tilde{p}_\mbbm{i}(\bar{x})\|_e^{{\mf A}^\#}\leq \|\theta_1\|_e^{{\mf A}^\#}\feql 1,\ \|\theta_1\|_e^{{\mf A}^\#}\feql 1\leq \|\tilde{p}_\mbbm{i}(\bar{x})\|_e^{{\mf A}^\#}\ \text{or} \\
&                \|\tilde{p}_\mbbm{i}(\bar{x})\|_e^{{\mf A}^\#}\leq 0\fle \|\theta_1\|_e^{{\mf A}^\#},\ 0\fle \|\theta_1\|_e^{{\mf A}^\#}\leq \|\tilde{p}_\mbbm{i}(\bar{x})\|_e^{{\mf A}^\#}\ \text{or} \\
&                \|\tilde{p}_\mbbm{i}(\bar{x})\|_e^{{\mf A}^\#}\leq \|\theta_1\|_e^{{\mf A}^\#}\fle 1,\ \|\theta_1\|_e^{{\mf A}^\#}\fle 1\leq \|\tilde{p}_\mbbm{i}(\bar{x})\|_e^{{\mf A}^\#}\ \text{or} \\
&                \|\tilde{p}_\mbbm{i}(\bar{x})\|_e^{{\mf A}^\#}\leq \bigfwedge_{u\in {\mc U}_{{\mf A}^\#}} \|\theta_1\|_{e[x/u]}^{{\mf A}^\#},\ 
                 \bigfwedge_{u\in {\mc U}_{{\mf A}^\#}} \|\theta_1\|_{e[x/u]}^{{\mf A}^\#}\leq \|\tilde{p}_\mbbm{i}(\bar{x})\|_e^{{\mf A}^\#}\ \text{or} \\
&                \|\tilde{p}_\mbbm{i}(\bar{x})\|^{{\mf A}^\#}\leq \bigfvee_{u\in {\mc U}_{{\mf A}^\#}} \|\theta_1\|_{e[x/u]}^{{\mf A}^\#},\ 
                 \bigfvee_{u\in {\mc U}_{{\mf A}^\#}} \|\theta_1\|_{e[x/u]}^{{\mf A}^\#}\leq \|\tilde{p}_\mbbm{i}(\bar{x})\|_e^{{\mf A}^\#}, \\[1mm]
& \text{either}\ \|\tilde{p}_\mbbm{i}(\bar{x})\|_e^{{\mf A}^\#}=\|\theta_1\|_e^{{\mf A}^\#}\frightarrow 0\ \text{or} \\ 
&                \|\tilde{p}_\mbbm{i}(\bar{x})\|_e^{{\mf A}^\#}=\|\theta_1\|_e^{{\mf A}^\#}\feql 0\ \text{or}\ 
                 \|\tilde{p}_\mbbm{i}(\bar{x})\|_e^{{\mf A}^\#}=\|\theta_1\|_e^{{\mf A}^\#}\feql 1\ \text{or} \\
&                \|\tilde{p}_\mbbm{i}(\bar{x})\|_e^{{\mf A}^\#}=0\fle \|\theta_1\|_e^{{\mf A}^\#}\ \text{or}\ 
                 \|\tilde{p}_\mbbm{i}(\bar{x})\|_e^{{\mf A}^\#}=\|\theta_1\|_e^{{\mf A}^\#}\fle 1\ \text{or} \\
&                \|\tilde{p}_\mbbm{i}(\bar{x})\|_e^{{\mf A}^\#}=\bigfwedge_{u\in {\mc U}_{{\mf A}^\#}} \|\theta_1\|_{e[x/u]}^{{\mf A}^\#}\ \text{or}\
                 \|\tilde{p}_\mbbm{i}(\bar{x})\|_e^{{\mf A}^\#}=\bigfvee_{u\in {\mc U}_{{\mf A}^\#}} \|\theta_1\|_{e[x/u]}^{{\mf A}^\#}, \\[1mm]
& \text{either}\ \|\tilde{p}_\mbbm{i}(\bar{x})\|_e^{{\mf A}^\#}=\|\tilde{p}_{\mbbm{i}_1}(\bar{x})\|_e^{{\mf A}^\#}\frightarrow 0\ \text{or} \\ 
&                \|\tilde{p}_\mbbm{i}(\bar{x})\|_e^{{\mf A}^\#}=\|\tilde{p}_{\mbbm{i}_1}(\bar{x})\|_e^{{\mf A}^\#}\feql 0\ \text{or}\ 
                 \|\tilde{p}_\mbbm{i}(\bar{x})\|_e^{{\mf A}^\#}=\|\tilde{p}_{\mbbm{i}_1}(\bar{x})\|_e^{{\mf A}^\#}\feql 1\ \text{or} \\
&                \|\tilde{p}_\mbbm{i}(\bar{x})\|_e^{{\mf A}^\#}=0\fle \|\tilde{p}_{\mbbm{i}_1}(\bar{x})\|_e^{{\mf A}^\#}\ \text{or}\ 
                 \|\tilde{p}_\mbbm{i}(\bar{x})\|_e^{{\mf A}^\#}=\|\tilde{p}_{\mbbm{i}_1}(\bar{x})\|_e^{{\mf A}^\#}\fle 1\ \text{or} \\
&                \|\tilde{p}_\mbbm{i}(\bar{x})\|_e^{{\mf A}^\#}=\bigfwedge_{u\in {\mc U}_{{\mf A}^\#}} \|\tilde{p}_{\mbbm{i}_1}(\bar{x})\|_{e[x/u]}^{{\mf A}^\#}\ \text{or}\
                 \|\tilde{p}_\mbbm{i}(\bar{x})\|_e^{{\mf A}^\#}=\bigfvee_{u\in {\mc U}_{{\mf A}^\#}} \|\tilde{p}_{\mbbm{i}_1}(\bar{x})\|_{e[x/u]}^{{\mf A}^\#};
\end{alignat*}
concerning Table \ref{tab3}, for every form of $\theta$, 
for all $C\in \mi{ClPrefix}$, 
${\mf A}^\#\models_e C$; 
${\mf A}^\#\models C$;
${\mf A}^\#\models \mi{ClPrefix}$;
${\mf A}^\#\models \tilde{p}_{\mbbm{i}_1}(\bar{x})\leftrightarrow \theta_1$,
$\mi{preds}(\tilde{p}_{\mbbm{i}_1}(\bar{x})\leftrightarrow \theta_1)\subseteq \mi{Pred}_{{\mc L}\cup \{\tilde{p}_{\mbbm{i}_1}\}}$,
${\mf A}^\#|_{{\mc L}\cup \{\tilde{p}_{\mbbm{i}_1}\}}\models \tilde{p}_{\mbbm{i}_1}(\bar{x})\leftrightarrow \theta_1$; 
by the induction hypothesis (b) for $\theta_1$, ${\mf A}^\#|_{{\mc L}\cup \{\tilde{p}_{\mbbm{i}_1}\}}$, $\tilde{p}_{\mbbm{i}_1}$, $J_1$, and $S_1$, 
there exists an interpretation ${\mf A}_1$ of ${\mc L}\cup \{\tilde{p}_{\mbbm{i}_1}\}\cup \{\tilde{p}_\mbbm{j} \,|\, \mbbm{j}\in J_1\}$ satisfying 
${\mf A}_1\models S_1$, ${\mf A}_1|_{{\mc L}\cup \{\tilde{p}_{\mbbm{i}_1}\}}={\mf A}^\#|_{{\mc L}\cup \{\tilde{p}_{\mbbm{i}_1}\}}$;
$\tilde{p}_\mbbm{i}, \tilde{p}_{\mbbm{i}_1}\not\in \mi{Pred}_{\mc L}$,
$\{\tilde{p}_\mbbm{j} \,|\, \mbbm{j}\in J_1\}\subseteq \tilde{\mbb{P}}$,
$\{\tilde{p}_\mbbm{j} \,|\, \mbbm{j}\in J_1\}\cap \mi{Pred}_{\mc L}=\tilde{\mbb{P}}\cap \mi{Pred}_{\mc L}=\emptyset$;
by (\ref{eq1g}), $\{\tilde{p}_\mbbm{i}\}$, $\{\tilde{p}_{\mbbm{i}_1}\}$, $\{\tilde{p}_\mbbm{j} \,|\, \mbbm{j}\in J_1\}$ are pairwise disjoint.
We define an expansion 
\begin{equation*}
{\mf A}'=\big({\mc U}_{\mf A},\{f^{\mf A} \,|\, f\in \mi{Func}_{\mc L}\},\{p^{\mf A} \,|\, p\in \mi{Pred}_{{\mc L}\cup \{\tilde{p}_\mbbm{i}\}}\}\cup 
                                                                         \{\tilde{p}_\mbbm{j}^{{\mf A}_1} \,|\, \mbbm{j}\in \{\mbbm{i}_1\}\cup J_1\}\big)
\end{equation*}
of ${\mf A}$ to ${\mc L}\cup \{\tilde{p}_\mbbm{i}\}\cup \{\tilde{p}_\mbbm{j} \,|\, \mbbm{j}\in J\overset{\text{(\ref{eq1f})}}{=\!\!=} \{\mbbm{i}_1\}\cup J_1\}$.
We get that
${\mf A}^\#|_{\mc L}={\mf A}|_{\mc L}$,
${\mf A}_1|_{{\mc L}\cup \{\tilde{p}_{\mbbm{i}_1}\}}={\mf A}^\#|_{{\mc L}\cup \{\tilde{p}_{\mbbm{i}_1}\}}$,
${\mc U}_{{\mf A}_1}={\mc U}_{{\mf A}^\#}$,
$\mi{preds}(\mi{ClPrefix})=\{\tilde{p}_\mbbm{i},\tilde{p}_{\mbbm{i}_1}\}$,
\begin{alignat*}{1}
& {\mf A}'|_{{\mc L}\cup \{\tilde{p}_\mbbm{i},\tilde{p}_{\mbbm{i}_1}\}}= \\
& \big({\mc U}_{\mf A},\{f^{\mf A} \,|\, f\in \mi{Func}_{\mc L}\},\{p^{\mf A} \,|\, p\in \mi{Pred}_{{\mc L}\cup \{\tilde{p}_\mbbm{i}\}}\}\cup \{\tilde{p}_{\mbbm{i}_1}^{{\mf A}_1}\}\big)= \\
& \big({\mc U}_{\mf A},\{f^{\mf A} \,|\, f\in \mi{Func}_{\mc L}\},\{p^{\mf A} \,|\, p\in \mi{Pred}_{{\mc L}\cup \{\tilde{p}_\mbbm{i}\}}\}\cup \{\tilde{p}_{\mbbm{i}_1}^{{\mf A}^\#}\}\big)= \\
& {\mf A}^\#\models \mi{ClPrefix};
\end{alignat*}
$\mi{preds}(S_1)\subseteq \mi{Pred}_{{\mc L}\cup \{\tilde{p}_{\mbbm{i}_1}\}\cup \{\tilde{p}_\mbbm{j} \,|\, \mbbm{j}\in J_1\}}$,
\begin{alignat*}{1}
& {\mf A}'|_{{\mc L}\cup \{\tilde{p}_{\mbbm{i}_1}\}\cup \{\tilde{p}_\mbbm{j} \,|\, \mbbm{j}\in J_1\}}= \\
& \big({\mc U}_{\mf A},\{f^{\mf A} \,|\, f\in \mi{Func}_{\mc L}\},\{p^{\mf A} \,|\, p\in \mi{Pred}_{\mc L}\}\cup \{\tilde{p}_\mbbm{j}^{{\mf A}_1} \,|\, \mbbm{j}\in \{\mbbm{i}_1\}\cup J_1\}\big)= \\
& \big({\mc U}_{{\mf A}^\#},\{f^{{\mf A}^\#} \,|\, f\in \mi{Func}_{\mc L}\},\{p^{{\mf A}^\#} \,|\, p\in \mi{Pred}_{\mc L}\}\cup \{\tilde{p}_\mbbm{j}^{{\mf A}_1} \,|\, \mbbm{j}\in \{\mbbm{i}_1\}\cup J_1\}\big)= \\
& \big({\mc U}_{{\mf A}_1},\{f^{{\mf A}_1} \,|\, f\in \mi{Func}_{\mc L}\},\{p^{{\mf A}_1} \,|\, p\in \mi{Pred}_{\mc L}\}\cup \{\tilde{p}_\mbbm{j}^{{\mf A}_1} \,|\, \mbbm{j}\in \{\mbbm{i}_1\}\cup J_1\}\big)= \\
& {\mf A}_1\models S_1;
\end{alignat*}
${\mf A}'\models S=\mi{ClPrefix}\cup S_1\cup S_2$, 
${\mf A}'|_{{\mc L}\cup \{\tilde{p}_\mbbm{i}\}}={\mf A}$.

Let ${\mf A}'$ be an interpretation of ${\mc L}\cup \{\tilde{p}_\mbbm{i}\}\cup \{\tilde{p}_\mbbm{j} \,|\, \mbbm{j}\in J\overset{\text{(\ref{eq1a})}}{=\!\!=} \{\mbbm{i}_1\}\cup J_1\}$ such that 
${\mf A}'\models S$.
Then $\mi{ClPrefix}, S_1\subseteq S$, ${\mf A}'\models \mi{ClPrefix}$,
${\mf A}'\models S_1$,
$\mi{preds}(S_1)\subseteq \mi{Pred}_{{\mc L}\cup \{\tilde{p}_{\mbbm{i}_1}\}\cup \{\tilde{p}_\mbbm{j} \,|\, \mbbm{j}\in J_1\}}$,
${\mf A}'|_{{\mc L}\cup \{\tilde{p}_{\mbbm{i}_1}\}\cup \{\tilde{p}_\mbbm{j} \,|\, \mbbm{j}\in J_1\}}\models S_1$;
by the induction hypothesis (b) for $\theta_1$, $\tilde{p}_{\mbbm{i}_1}$, ${\mf A}'|_{{\mc L}\cup \{\tilde{p}_{\mbbm{i}_1}\}\cup \{\tilde{p}_\mbbm{j} \,|\, \mbbm{j}\in J_1\}}$, $J_1$, and $S_1$,
there exists an interpretation ${\mf A}_1$ of ${\mc L}\cup \{\tilde{p}_{\mbbm{i}_1}\}$ satisfying 
${\mf A}_1\models \tilde{p}_{\mbbm{i}_1}(\bar{x})\leftrightarrow \theta_1$, ${\mf A}_1={\mf A}'|_{{\mc L}\cup \{\tilde{p}_{\mbbm{i}_1}\}}$;
$\mi{preds}(\tilde{p}_{\mbbm{i}_1}(\bar{x})\leftrightarrow \theta_1)\subseteq \mi{Pred}_{{\mc L}\cup \{\tilde{p}_{\mbbm{i}_1}\}}$,
${\mf A}'|_{{\mc L}\cup \{\tilde{p}_{\mbbm{i}_1}\}}={\mf A}_1\models \tilde{p}_{\mbbm{i}_1}(\bar{x})\leftrightarrow \theta_1$;
for all $e\in {\mc S}_{{\mf A}'}$,
\begin{alignat*}{1}
& \|\tilde{p}_{\mbbm{i}_1}(\bar{x})\leftrightarrow \theta_1\|_e^{{\mf A}'}=1, \\
& (\|\tilde{p}_{\mbbm{i}_1}(\bar{x})\|_e^{{\mf A}'}\frightarrow \|\theta_1\|_e^{{\mf A}'})\fwedge (\|\theta_1\|_e^{{\mf A}'}\frightarrow \|\tilde{p}_{\mbbm{i}_1}(\bar{x})\|_e^{{\mf A}'})=1, \\
& \|\tilde{p}_{\mbbm{i}_1}(\bar{x})\|_e^{{\mf A}'}\frightarrow \|\theta_1\|_e^{{\mf A}'}=1,\ \|\theta_1\|_e^{{\mf A}'}\frightarrow \|\tilde{p}_{\mbbm{i}_1}(\bar{x})\|_e^{{\mf A}'}=1, \\
& \|\tilde{p}_{\mbbm{i}_1}(\bar{x})\|_e^{{\mf A}'}\leq \|\theta_1\|_e^{{\mf A}'},\ \|\theta_1\|_e^{{\mf A}'}\leq \|\tilde{p}_{\mbbm{i}_1}(\bar{x})\|_e^{{\mf A}'}, \\
& \|\tilde{p}_{\mbbm{i}_1}(\bar{x})\|_e^{{\mf A}'}=\|\theta_1\|_e^{{\mf A}'};  
\end{alignat*}
concerning Table \ref{tab3}, for every form of $\theta$, 
\begin{alignat*}{1}
& \text{either}\ \|\tilde{p}_\mbbm{i}(\bar{x})\|_e^{{\mf A}'}=\|\tilde{p}_{\mbbm{i}_1}(\bar{x})\|_e^{{\mf A}'}\frightarrow 0\ \text{or} \\ 
&                \|\tilde{p}_\mbbm{i}(\bar{x})\|_e^{{\mf A}'}=\|\tilde{p}_{\mbbm{i}_1}(\bar{x})\|_e^{{\mf A}'}\feql 0\ \text{or}\ 
                 \|\tilde{p}_\mbbm{i}(\bar{x})\|_e^{{\mf A}'}=\|\tilde{p}_{\mbbm{i}_1}(\bar{x})\|_e^{{\mf A}'}\feql 1\ \text{or} \\
&                \|\tilde{p}_\mbbm{i}(\bar{x})\|_e^{{\mf A}'}=0\fle \|\tilde{p}_{\mbbm{i}_1}(\bar{x})\|_e^{{\mf A}'}\ \text{or}\ 
                 \|\tilde{p}_\mbbm{i}(\bar{x})\|_e^{{\mf A}'}=\|\tilde{p}_{\mbbm{i}_1}(\bar{x})\|_e^{{\mf A}'}\fle 1\ \text{or} \\
&                \|\tilde{p}_\mbbm{i}(\bar{x})\|_e^{{\mf A}'}=\bigfwedge_{u\in {\mc U}_{{\mf A}'}} \|\tilde{p}_{\mbbm{i}_1}(\bar{x})\|_{e[x/u]}^{{\mf A}'}\ \text{or}\
                 \|\tilde{p}_\mbbm{i}(\bar{x})\|_e^{{\mf A}'}=\bigfvee_{u\in {\mc U}_{{\mf A}'}} \|\tilde{p}_{\mbbm{i}_1}(\bar{x})\|_{e[x/u]}^{{\mf A}'}, \\[1mm]
& \text{either}\ \|\tilde{p}_\mbbm{i}(\bar{x})\|_e^{{\mf A}'}=\|\theta_1\|_e^{{\mf A}'}\frightarrow 0\ \text{or} \\ 
&                \|\tilde{p}_\mbbm{i}(\bar{x})\|_e^{{\mf A}'}=\|\theta_1\|_e^{{\mf A}'}\feql 0\ \text{or}\ 
                 \|\tilde{p}_\mbbm{i}(\bar{x})\|_e^{{\mf A}'}=\|\theta_1\|_e^{{\mf A}'}\feql 1\ \text{or} \\
&                \|\tilde{p}_\mbbm{i}(\bar{x})\|_e^{{\mf A}'}=0\fle \|\theta_1\|_e^{{\mf A}'}\ \text{or}\ 
                 \|\tilde{p}_\mbbm{i}(\bar{x})\|_e^{{\mf A}'}=\|\theta_1\|_e^{{\mf A}'}\fle 1\ \text{or} \\
&                \|\tilde{p}_\mbbm{i}(\bar{x})\|_e^{{\mf A}'}=\bigfwedge_{u\in {\mc U}_{{\mf A}'}} \|\theta_1\|_{e[x/u]}^{{\mf A}'}\ \text{or}\
                 \|\tilde{p}_\mbbm{i}(\bar{x})\|_e^{{\mf A}'}=\bigfvee_{u\in {\mc U}_{{\mf A}'}} \|\theta_1\|_{e[x/u]}^{{\mf A}'}, \\[1mm]
& \text{either}\ \|\tilde{p}_\mbbm{i}(\bar{x})\|_e^{{\mf A}'}\leq \|\theta_1\|_e^{{\mf A}'}\frightarrow 0,\ \|\theta_1\|_e^{{\mf A}'}\frightarrow 0\leq \|\tilde{p}_\mbbm{i}(\bar{x})\|_e^{{\mf A}'}\ \text{or} \\
&                \|\tilde{p}_\mbbm{i}(\bar{x})\|_e^{{\mf A}'}\leq \|\theta_1\|_e^{{\mf A}'}\feql 0,\ \|\theta_1\|_e^{{\mf A}'}\feql 0\leq \|\tilde{p}_\mbbm{i}(\bar{x})\|_e^{{\mf A}'}\ \text{or} \\
&                \|\tilde{p}_\mbbm{i}(\bar{x})\|_e^{{\mf A}'}\leq \|\theta_1\|_e^{{\mf A}'}\feql 1,\ \|\theta_1\|_e^{{\mf A}'}\feql 1\leq \|\tilde{p}_\mbbm{i}(\bar{x})\|_e^{{\mf A}'}\ \text{or} \\
&                \|\tilde{p}_\mbbm{i}(\bar{x})\|_e^{{\mf A}'}\leq 0\fle \|\theta_1\|_e^{{\mf A}'},\ 0\fle \|\theta_1\|_e^{{\mf A}'}\leq \|\tilde{p}_\mbbm{i}(\bar{x})\|_e^{{\mf A}'}\ \text{or} \\
&                \|\tilde{p}_\mbbm{i}(\bar{x})\|_e^{{\mf A}'}\leq \|\theta_1\|_e^{{\mf A}'}\fle 1,\ \|\theta_1\|_e^{{\mf A}'}\fle 1\leq \|\tilde{p}_\mbbm{i}(\bar{x})\|_e^{{\mf A}'}\ \text{or} \\
&                \|\tilde{p}_\mbbm{i}(\bar{x})\|_e^{{\mf A}'}\leq \bigfwedge_{u\in {\mc U}_{{\mf A}'}} \|\theta_1\|_{e[x/u]}^{{\mf A}'},\ 
                 \bigfwedge_{u\in {\mc U}_{{\mf A}'}} \|\theta_1\|_{e[x/u]}^{{\mf A}'}\leq \|\tilde{p}_\mbbm{i}(\bar{x})\|_e^{{\mf A}'}\ \text{or} \\
&                \|\tilde{p}_\mbbm{i}(\bar{x})\|^{{\mf A}'}\leq \bigfvee_{u\in {\mc U}_{{\mf A}'}} \|\theta_1\|_{e[x/u]}^{{\mf A}'},\ 
                 \bigfvee_{u\in {\mc U}_{{\mf A}'}} \|\theta_1\|_{e[x/u]}^{{\mf A}'}\leq \|\tilde{p}_\mbbm{i}(\bar{x})\|_e^{{\mf A}'}, \\[1mm]
& \text{either}\ (\|\tilde{p}_\mbbm{i}(\bar{x})\|_e^{{\mf A}'}\frightarrow (\|\theta_1\|_e^{{\mf A}'}\frightarrow 0))\fwedge 
                 ((\|\theta_1\|_e^{{\mf A}'}\frightarrow 0)\frightarrow \|\tilde{p}_\mbbm{i}(\bar{x})\|_e^{{\mf A}'})=1\ \text{or} \\
&                (\|\tilde{p}_\mbbm{i}(\bar{x})\|_e^{{\mf A}'}\frightarrow (\|\theta_1\|_e^{{\mf A}'}\feql 0))\fwedge 
                 ((\|\theta_1\|_e^{{\mf A}'}\feql 0)\frightarrow \|\tilde{p}_\mbbm{i}(\bar{x})\|_e^{{\mf A}'})=1\ \text{or} \\
&                (\|\tilde{p}_\mbbm{i}(\bar{x})\|_e^{{\mf A}'}\frightarrow (\|\theta_1\|_e^{{\mf A}'}\feql 1))\fwedge 
                 ((\|\theta_1\|_e^{{\mf A}'}\feql 1)\frightarrow \|\tilde{p}_\mbbm{i}(\bar{x})\|_e^{{\mf A}'})=1\ \text{or} \\
&                (\|\tilde{p}_\mbbm{i}(\bar{x})\|_e^{{\mf A}'}\frightarrow (0\fle \|\theta_1\|_e^{{\mf A}'}))\fwedge 
                 ((0\fle \|\theta_1\|_e^{{\mf A}'})\frightarrow \|\tilde{p}_\mbbm{i}(\bar{x})\|_e^{{\mf A}'})=1\ \text{or} \\
&                (\|\tilde{p}_\mbbm{i}(\bar{x})\|_e^{{\mf A}'}\frightarrow (\|\theta_1\|_e^{{\mf A}'}\fle 1))\fwedge 
                 ((\|\theta_1\|_e^{{\mf A}'}\fle 1)\frightarrow \|\tilde{p}_\mbbm{i}(\bar{x})\|_e^{{\mf A}'})=1\ \text{or} \\ 
&                (\|\tilde{p}_\mbbm{i}(\bar{x})\|_e^{{\mf A}'}\frightarrow (\bigfwedge_{u\in {\mc U}_{{\mf A}'}} \|\theta_1\|_{e[x/u]}^{{\mf A}'}))\fwedge
                 ((\bigfwedge_{u\in {\mc U}_{{\mf A}'}} \|\theta_1\|_{e[x/u]}^{{\mf A}'})\frightarrow \|\tilde{p}_\mbbm{i}(\bar{x})\|_e^{{\mf A}'})=1\ \text{or} \\ 
&                (\|\tilde{p}_\mbbm{i}(\bar{x})\|_e^{{\mf A}'}\frightarrow (\bigfvee_{u\in {\mc U}_{{\mf A}'}} \|\theta_1\|_{e[x/u]}^{{\mf A}'}))\fwedge
                 ((\bigfvee_{u\in {\mc U}_{{\mf A}'}} \|\theta_1\|_{e[x/u]}^{{\mf A}'})\frightarrow \|\tilde{p}_\mbbm{i}(\bar{x})\|_e^{{\mf A}'})=1, \\[1mm]
& \text{either}\ \|\tilde{p}_\mbbm{i}(\bar{x})\leftrightarrow (\theta_1\rightarrow \gz)\|_e^{{\mf A}'}=1\ \text{or} \\ 
&                \|\tilde{p}_\mbbm{i}(\bar{x})\leftrightarrow (\theta_1\geql \gz)\|_e^{{\mf A}'}=1\ \text{or}\
                 \|\tilde{p}_\mbbm{i}(\bar{x})\leftrightarrow (\theta_1\geql \gu)\|_e^{{\mf A}'}=1\ \text{or} \\
&                \|\tilde{p}_\mbbm{i}(\bar{x})\leftrightarrow (\gz\gle \theta_1)\|_e^{{\mf A}'}=1\ \text{or}\
                 \|\tilde{p}_\mbbm{i}(\bar{x})\leftrightarrow (\theta_1\gle \gu)\|_e^{{\mf A}'}=1,\ \text{or} \\ 
&                \|\tilde{p}_\mbbm{i}(\bar{x})\leftrightarrow (\forall x\, \theta_1)\|_e^{{\mf A}'}=1\ \text{or}\
                 \|\tilde{p}_\mbbm{i}(\bar{x})\leftrightarrow (\exists x\, \theta_1)\|_e^{{\mf A}'}=1, \\[1mm] 
& \|\tilde{p}_\mbbm{i}(\bar{x})\leftrightarrow \theta\|_e^{{\mf A}'}=1,
\end{alignat*}
${\mf A}'\models_e \tilde{p}_\mbbm{i}(\bar{x})\leftrightarrow \theta$;
${\mf A}'\models \tilde{p}_\mbbm{i}(\bar{x})\leftrightarrow \theta$.
We put ${\mf A}={\mf A}'|_{{\mc L}\cup \{\tilde{p}_\mbbm{i}\}}$.
Hence, ${\mf A}'\models \tilde{p}_\mbbm{i}(\bar{x})\leftrightarrow \theta$,
$\mi{preds}(\tilde{p}_\mbbm{i}(\bar{x})\leftrightarrow \theta)\subseteq \mi{Pred}_{{\mc L}\cup \{\tilde{p}_\mbbm{i}\}}$,
${\mf A}\models \tilde{p}_\mbbm{i}(\bar{x})\leftrightarrow \theta$, ${\mf A}={\mf A}'|_{{\mc L}\cup \{\tilde{p}_\mbbm{i}\}}$;
(b) holds.
\qed
\end{proof}

\subsection{Full proofs of the points (a,c--e) and the statements (\ref{eq1c}) and (\ref{eq1h}) of Lemma \ref{le11}}
\label{S7.1c}

\begin{proof}
Case 1 (the base case):
$\mi{card}(J)=\mi{card}(\emptyset)=0\leq |\theta|-1$; 
(a) holds.

$|S|=|\{\tilde{p}_\mbbm{i}(\bar{x})\geql \theta\}|=2+|\theta|+|\bar{x}|<25\cdot |\theta|\cdot (1+|\bar{x}|)$;
$S=\{\tilde{p}_\mbbm{i}(\bar{x})\geql \theta\}$ can be built up from $\theta$ and $\tilde{f}_0(\bar{x})$ via a trivial preorder traversal of $\theta$ 
with $\#{\mc O}(\theta,\tilde{f}_0(\bar{x}))\in O(|S|)=O(|\theta|+|\bar{x}|)\subseteq O(|\theta|\cdot (1+|\bar{x}|))$; 
(c) holds.

$\mi{preds}(\theta)\subseteq \mi{Pred}_{\mc L}$, $\mi{preds}(\theta)\cap \tilde{\mbb{P}}=\mi{Pred}_{\mc L}\cap \tilde{\mbb{P}}=\emptyset$;
for all $C\in S=\{\tilde{p}_\mbbm{i}(\bar{x})\geql \theta\}$,
$C=\tilde{p}_\mbbm{i}(\bar{x})\geql \theta$,
$\emptyset\neq \mi{preds}(C)\cap \tilde{\mbb{P}}=\mi{preds}(\tilde{p}_\mbbm{i}(\bar{x})\geql \theta)\cap \tilde{\mbb{P}}=
 (\mi{preds}(\tilde{p}_\mbbm{i}(\bar{x}))\cup \mi{preds}(\theta))\cap \tilde{\mbb{P}}=(\{\tilde{p}_\mbbm{i}\}\cup \mi{preds}(\theta))\cap \tilde{\mbb{P}}=
 (\{\tilde{p}_\mbbm{i}\}\cap \tilde{\mbb{P}})\cup (\mi{preds}(\theta)\cap \tilde{\mbb{P}})=\{\tilde{p}_\mbbm{i}\}$;
$\tilde{p}_\mbbm{i}(\bar{x})\in \mi{Atom}_{{\mc L}\cup \{\tilde{p}_\mbbm{i}\}}$, $\theta\in \mi{Atom}_{\mc L}\cup \overline{C}_{\mc L}$,
$\gu\not\in \mi{Atom}_{{\mc L}\cup \{\tilde{p}_\mbbm{i}\}}\cup \overline{C}_{\mc L}$, $\gu\neq \tilde{p}_\mbbm{i}(\bar{x}), \theta$, 
$\tilde{p}_\mbbm{i}(\bar{x})\geql \gu, \tilde{p}_\mbbm{i}(\bar{x})\gle \gu\neq \tilde{p}_\mbbm{i}(\bar{x})\geql \theta$;
$\tilde{p}_\mbbm{i}(\bar{x})\geql \gu, \tilde{p}_\mbbm{i}(\bar{x})\gle \gu\not\in S=\{\tilde{p}_\mbbm{i}(\bar{x})\geql \theta\}$; 
(d) holds.

$\mi{tcons}(S)-\{\gz,\gu\}=\mi{tcons}(\tilde{p}_\mbbm{i}(\bar{x})\geql \theta)-\{\gz,\gu\}=(\mi{tcons}(\tilde{p}_\mbbm{i}(\bar{x}))\cup \mi{tcons}(\theta))-\{\gz,\gu\}=\mi{tcons}(\theta)-\{\gz,\gu\}$;
(e) holds.

Case 2.1 (the binary interpolation case):
Concerning Tables \ref{tab2} and \ref{tab22}, for every form of $\theta$, for all $C\in \mi{ClPrefix}$, $\tilde{p}_\mbbm{i}\in \mi{preds}(C)$;
for both $i$, 
by the induction hypothesis (d) for $\theta_i$, $S_i$, $\tilde{p}_{\mbbm{i}_i}$, and $J_i$, 
for all $C\in S_i$, $\emptyset\neq \mi{preds}(C)\cap \tilde{\mbb{P}}\subseteq \{\tilde{p}_{\mbbm{i}_i}\}\cup \{\tilde{p}_\mbbm{j} \,|\, \mbbm{j}\in J_i\}$;
for all $C_0\in \mi{ClPrefix}$, $C_1\in S_1$, and $C_2\in S_2$,
$\tilde{p}_\mbbm{i}\in \mi{preds}(C_0)$;
for both $i$, 
$\{\tilde{p}_\mbbm{i}\}\cap (\{\tilde{p}_{\mbbm{i}_i}\}\cup \{\tilde{p}_\mbbm{j} \,|\, \mbbm{j}\in J_i\})\overset{\text{(\ref{eq1b})}}{=\!\!=} \emptyset$,
$\tilde{p}_\mbbm{i}\not\in \mi{preds}(C_i)\cap \tilde{\mbb{P}}\subseteq \{\tilde{p}_{\mbbm{i}_i}\}\cup \{\tilde{p}_\mbbm{j} \,|\, \mbbm{j}\in J_i\}$,
$\tilde{p}_\mbbm{i}\in \tilde{\mbb{P}}$, $\tilde{p}_\mbbm{i}\not\in \mi{preds}(C_i)$, $\mi{preds}(C_0)\neq \mi{preds}(C_i)$, $C_0\neq C_i$;
$(\mi{preds}(C_1)\cap \tilde{\mbb{P}})\cap (\mi{preds}(C_2)\cap \tilde{\mbb{P}})=
 (\{\tilde{p}_{\mbbm{i}_1}\}\cup \{\tilde{p}_\mbbm{j} \,|\, \mbbm{j}\in J_1\})\cap (\{\tilde{p}_{\mbbm{i}_2}\}\cup \{\tilde{p}_\mbbm{j} \,|\, \mbbm{j}\in J_2\})\overset{\text{(\ref{eq1b})}}{=\!\!=} 
 \emptyset$;
for both $i$, $\mi{preds}(C_i)\cap \tilde{\mbb{P}}\neq \emptyset$;
$\mi{preds}(C_1)\cap \tilde{\mbb{P}}\neq \mi{preds}(C_2)\cap \tilde{\mbb{P}}$, $\mi{preds}(C_1)\neq \mi{preds}(C_2)$, $C_1\neq C_2$;
\begin{equation*}
\mi{ClPrefix}, S_1, S_2\ \text{are pairwise disjoint};
\end{equation*}
(\ref{eq1c}) holds.

$|\theta|=|\theta_1\diamond \theta_2|=1+|\theta_1|+|\theta_2|$;
for both $i$, by the induction hypothesis (a) for $\theta_i$ and $J_i$, $\mi{card}(J_i)\leq |\theta_i|-1$;
$\mi{card}(J)\overset{\text{(\ref{eq1a})}}{=\!\!=} \mi{card}(\{\mbbm{i}_1\}\cup J_1\cup \{\mbbm{i}_2\}\cup J_2)\overset{\text{(\ref{eq1b})}}{=\!\!=} 
                                                   \mi{card}(\{\mbbm{i}_1\})+\mi{card}(J_1)+\mi{card}(\{\mbbm{i}_2\})+\mi{card}(J_2)\leq 2+|\theta_1|-1+|\theta_2|-1=|\theta|-1$; 
(a) holds.

Concerning Tables \ref{tab2} and \ref{tab22}, for every form of $\theta$, $1\leq |\mi{ClPrefix}|<25\cdot (1+|\bar{x}|)$;
$\mi{ClPrefix}$ can be built up from $\tilde{f}_0(\bar{x})$ with $\#{\mc O}(\tilde{f}_0(\bar{x}))\in O(|\mi{ClPrefix}|)=O(1+|\bar{x}|)$;
for both $i$, 
by the induction hypothesis (c) for $\theta_i$ and $S_i$, 
$|S_i|\leq 25\cdot |\theta_i|\cdot (1+|\bar{x}|)$;
$S_i$ can be built up from $\theta_i$ and $\tilde{f}_0(\bar{x})$ via a preorder traversal of $\theta_i$ with $\#{\mc O}(\theta_i,\tilde{f}_0(\bar{x}))\in O(|\theta_i|\cdot (1+|\bar{x}|))$;
$|S|=|\mi{ClPrefix}\cup S_1\cup S_2|\overset{\text{(\ref{eq1c})}}{=\!\!=} |\mi{ClPrefix}|+|S_1|+|S_2|<
     25\cdot (1+|\bar{x}|)+25\cdot |\theta_1|\cdot (1+|\bar{x}|)+25\cdot |\theta_2|\cdot (1+|\bar{x}|)=25\cdot (1+|\theta_1|+|\theta_2|)\cdot (1+|\bar{x}|)=25\cdot |\theta|\cdot (1+|\bar{x}|)$;
$S=\mi{ClPrefix}\cup S_1\cup S_2$ can be built up from $\theta$ and $\tilde{f}_0(\bar{x})$ via a preorder traversal of $\theta$ 
with $\#{\mc O}(\theta,\tilde{f}_0(\bar{x}))\in O(1+|\bar{x}|+|\theta_1|\cdot (1+|\bar{x}|)+|\theta_2|\cdot (1+|\bar{x}|))=
                                                O((1+|\theta_1|+|\theta_2|)\cdot (1+|\bar{x}|))=O(|\theta|\cdot (1+|\bar{x}|))$; 
(c) holds.

Concerning Tables \ref{tab2} and \ref{tab22}, for every form of $\theta$,
for all $C\in \mi{ClPrefix}$, 
$\emptyset\neq \mi{preds}(C)\cap \tilde{\mbb{P}}=\{\tilde{p}_\mbbm{i},\tilde{p}_{\mbbm{i}_1},\tilde{p}_{\mbbm{i}_2}\}\subseteq
               \{\tilde{p}_\mbbm{i}\}\cup \{\tilde{p}_\mbbm{j} \,|\, \mbbm{j}\in J\overset{\text{(\ref{eq1a})}}{=\!\!=} \{\mbbm{i}_1\}\cup J_1\cup \{\mbbm{i}_2\}\cup J_2\}$;
$\tilde{p}_\mbbm{i}(\bar{x})\geql \gu, \tilde{p}_\mbbm{i}(\bar{x})\gle \gu\not\in \mi{ClPrefix}$;
for both $i$, 
by the induction hypothesis (d) for $\theta_i$, $S_i$, $\tilde{p}_{\mbbm{i}_i}$, and $J_i$,
for all $C\in S_i$,
$\emptyset\neq \mi{preds}(C)\cap \tilde{\mbb{P}}\subseteq \{\tilde{p}_{\mbbm{i}_i}\}\cup \{\tilde{p}_\mbbm{j} \,|\, \mbbm{j}\in J_i\}\subseteq
               \{\tilde{p}_\mbbm{i}\}\cup \{\tilde{p}_\mbbm{j} \,|\, \mbbm{j}\in J\overset{\text{(\ref{eq1a})}}{=\!\!=} \{\mbbm{i}_1\}\cup J_1\cup \{\mbbm{i}_2\}\cup J_2\}$,
$\{\tilde{p}_\mbbm{i}\}\cap (\{\tilde{p}_{\mbbm{i}_i}\}\cup \{\tilde{p}_\mbbm{j} \,|\, \mbbm{j}\in J_i\})\overset{\text{(\ref{eq1b})}}{=\!\!=} \emptyset$,
$\tilde{p}_\mbbm{i}\not\in \mi{preds}(C)\cap \tilde{\mbb{P}}\subseteq \{\tilde{p}_{\mbbm{i}_i}\}\cup \{\tilde{p}_\mbbm{j} \,|\, \mbbm{j}\in J_i\}$,
$\tilde{p}_\mbbm{i}\in \tilde{\mbb{P}}$, $\tilde{p}_\mbbm{i}\not\in \mi{preds}(C)$;
for both $\diamond^\#\in \{\geql,\gle\}$, 
$\tilde{p}_\mbbm{i}\in \mi{preds}(\tilde{p}_\mbbm{i}(\bar{x})\diamond^\# \gu)$, $\mi{preds}(\tilde{p}_\mbbm{i}(\bar{x})\diamond^\# \gu)\neq \mi{preds}(C)$, $\tilde{p}_\mbbm{i}(\bar{x})\diamond^\# \gu\neq C$;   
$\tilde{p}_\mbbm{i}(\bar{x})\geql \gu, \tilde{p}_\mbbm{i}(\bar{x})\gle \gu\not\in S_i$;
for all $C\in S=\mi{ClPrefix}\cup S_1\cup S_2$, $\emptyset\neq \mi{preds}(C)\cap \tilde{\mbb{P}}\subseteq \{\tilde{p}_\mbbm{i}\}\cup \{\tilde{p}_\mbbm{j} \,|\, \mbbm{j}\in J\}$;
$\tilde{p}_\mbbm{i}(\bar{x})\geql \gu, \tilde{p}_\mbbm{i}(\bar{x})\gle \gu\not\in S=\mi{ClPrefix}\cup S_1\cup S_2$; 
(d) holds.

Concerning Tables \ref{tab2} and \ref{tab22}, for every form of $\theta$, $\mi{tcons}(\mi{ClPrefix})-\{\gz,\gu\}=\emptyset$;
for both $i$, by the induction hypothesis (e) for $\theta_i$ and $S_i$, $\mi{tcons}(S_i)-\{\gz,\gu\}=\mi{tcons}(\theta_i)-\{\gz,\gu\}$;
$\mi{tcons}(S)-\{\gz,\gu\}=\mi{tcons}(\mi{ClPrefix}\cup S_1\cup S_2)-\{\gz,\gu\}=
                           (\mi{tcons}(\mi{ClPrefix})\cup \mi{tcons}(S_1)\cup \mi{tcons}(S_2))-\{\gz,\gu\}=
                           (\mi{tcons}(\mi{ClPrefix})-\{\gz,\gu\})\cup (\mi{tcons}(S_1)-\{\gz,\gu\})\cup (\mi{tcons}(S_2)-\{\gz,\gu\})=
                           (\mi{tcons}(\theta_1)-\{\gz,\gu\})\cup (\mi{tcons}(\theta_2)-\{\gz,\gu\})=
                           (\mi{tcons}(\theta_1)\cup \mi{tcons}(\theta_2))-\{\gz,\gu\}=\mi{tcons}(\theta)-\{\gz,\gu\}$; 
(e) holds.

Case 2.2 (the unary interpolation case):
Concerning Table \ref{tab3}, for every form of $\theta$, for all $C\in \mi{ClPrefix}$, $\tilde{p}_\mbbm{i}\in \mi{atoms}(C)$;
by the induction hypothesis (d) for $\theta_1$, $S_1$, $\tilde{p}_{\mbbm{i}_1}$, and $J_1$, 
for all $C\in S_1$, $\mi{preds}(C)\cap \tilde{\mbb{P}}\subseteq \{\tilde{p}_{\mbbm{i}_1}\}\cup \{\tilde{p}_\mbbm{j} \,|\, \mbbm{j}\in J_1\}$;
for all $C_0\in \mi{ClPrefix}$ and $C_1\in S_1$,
$\tilde{p}_\mbbm{i}\in \mi{preds}(C_0)$, 
$\{\tilde{p}_\mbbm{i}\}\cap (\{\tilde{p}_{\mbbm{i}_1}\}\cup \{\tilde{p}_\mbbm{j} \,|\, \mbbm{j}\in J_1\})\overset{\text{(\ref{eq1g})}}{=\!\!=} \emptyset$,
$\tilde{p}_\mbbm{i}\not\in \mi{preds}(C_1)\cap \tilde{\mbb{P}}\subseteq \{\tilde{p}_{\mbbm{i}_1}\}\cup \{\tilde{p}_\mbbm{j} \,|\, \mbbm{j}\in J_1\}$,
$\tilde{p}_\mbbm{i}\in \tilde{\mbb{P}}$, $\tilde{p}_\mbbm{i}\not\in \mi{preds}(C_1)$, $\mi{preds}(C_0)\neq \mi{preds}(C_1)$, $C_0\neq C_1$;
\begin{equation*} 
\mi{ClPrefix}\cap S_1=\emptyset;
\end{equation*}
(\ref{eq1h}) holds.

$|\theta|=|\theta_1\rightarrow \gz|=|\theta_1\geql \gz|=|\theta_1\geql \gu|=|\gz\gle \theta_1|=|\theta_1\gle \gu|=|Q x\, \theta_1|=2+|\theta_1|$;
by the induction hypothesis (a) for $\theta_1$ and $J_1$, $\mi{card}(J_1)\leq |\theta_1|-1$;
$\mi{card}(J)\overset{\text{(\ref{eq1f})}}{=\!\!=} \mi{card}(\{\mbbm{i}_1\}\cup J_1)\overset{\text{(\ref{eq1g})}}{=\!\!=} \mi{card}(\{\mbbm{i}_1\})+\mi{card}(J_1)\leq 1+|\theta_1|-1=|\theta|-2<
 |\theta|-1$; 
(a) holds.

Concerning Table \ref{tab3}, for every form of $\theta$, $1\leq |\mi{ClPrefix}|<25\cdot (1+|\bar{x}|)$;
$\mi{ClPrefix}$ can be built up from $\tilde{f}_0(\bar{x})$ with $\#{\mc O}(\tilde{f}_0(\bar{x}))\in O(|\mi{ClPrefix}|)=O(1+|\bar{x}|)$;
by the induction hypothesis (c) for $\theta_1$ and $S_1$,
$|S_1|\leq 25\cdot |\theta_1|\cdot (1+|\bar{x}|)$;
$S_1$ can be built up from $\theta_1$ and $\tilde{f}_0(\bar{x})$ via a preorder traversal of $\theta_1$ with $\#{\mc O}(\theta_1,\tilde{f}_0(\bar{x}))\in O(|\theta_1|\cdot (1+|\bar{x}|))$;
$|S|=|\mi{ClPrefix}\cup S_1|\overset{\text{(\ref{eq1h})}}{=\!\!=} |\mi{ClPrefix}|+|S_1|<25\cdot (1+|\bar{x}|)+25\cdot |\theta_1|\cdot (1+|\bar{x}|)<
     25\cdot (2+|\theta_1|)\cdot (1+|\bar{x}|)=25\cdot |\theta|\cdot (1+|\bar{x}|)$;
$S=\mi{ClPrefix}\cup S_1$ can be built up from $\theta$ and $\tilde{f}_0(\bar{x})$ via a preorder traversal of $\theta$ 
with $\#{\mc O}(\theta,\tilde{f}_0(\bar{x}))\in O(1+|\bar{x}|+|\theta_1|\cdot (1+|\bar{x}|))=O((2+|\theta_1|)\cdot (1+|\bar{x}|))=O(|\theta|\cdot (1+|\bar{x}|))$; 
(c) holds.

Concerning Table \ref{tab3}, for every form of $\theta$,
for all $C\in \mi{ClPrefix}$, 
$\emptyset\neq \mi{preds}(C)\cap \tilde{\mbb{P}}=\{\tilde{p}_\mbbm{i},\tilde{p}_{\mbbm{i}_1}\}\subseteq
               \{\tilde{p}_\mbbm{i}\}\cup \{\tilde{p}_\mbbm{j} \,|\, \mbbm{j}\in J\overset{\text{(\ref{eq1f})}}{=\!\!=} \{\mbbm{i}_1\}\cup J_1\}$;
$\tilde{p}_\mbbm{i}(\bar{x})\geql \gu, \tilde{p}_\mbbm{i}(\bar{x})\gle \gu\not\in \mi{ClPrefix}$;
by the induction hypothesis (d) for $\theta_1$, $S_1$, $\tilde{p}_{\mbbm{i}_1}$, and $J_1$,
for all $C\in S_1$,
$\emptyset\neq \mi{preds}(C)\cap \tilde{\mbb{P}}\subseteq \{\tilde{p}_{\mbbm{i}_1}\}\cup \{\tilde{p}_\mbbm{j} \,|\, \mbbm{j}\in J_1\}\subseteq
               \{\tilde{p}_\mbbm{i}\}\cup \{\tilde{p}_\mbbm{j} \,|\, \mbbm{j}\in J\overset{\text{(\ref{eq1f})}}{=\!\!=} \{\mbbm{i}_1\}\cup J_1\}$,
$\{\tilde{p}_\mbbm{i}\}\cap (\{\tilde{p}_{\mbbm{i}_1}\}\cup \{\tilde{p}_\mbbm{j} \,|\, \mbbm{j}\in J_1\})\overset{\text{(\ref{eq1g})}}{=\!\!=} \emptyset$,
$\tilde{p}_\mbbm{i}\not\in \mi{preds}(C)\cap \tilde{\mbb{P}}\subseteq \{\tilde{p}_{\mbbm{i}_1}\}\cup \{\tilde{p}_\mbbm{j} \,|\, \mbbm{j}\in J_1\}$,
$\tilde{p}_\mbbm{i}\in \tilde{\mbb{P}}$, $\tilde{p}_\mbbm{i}\not\in \mi{preds}(C)$;
for both $\diamond^\#\in \{\geql,\gle\}$, 
$\tilde{p}_\mbbm{i}\in \mi{preds}(\tilde{p}_\mbbm{i}(\bar{x})\diamond^\# \gu)$, $\mi{preds}(\tilde{p}_\mbbm{i}(\bar{x})\diamond^\# \gu)\neq \mi{preds}(C)$, $\tilde{p}_\mbbm{i}(\bar{x})\diamond^\# \gu\neq C$;
$\tilde{p}_\mbbm{i}(\bar{x})\geql \gu, \tilde{p}_\mbbm{i}(\bar{x})\gle \gu\not\in S_1$;
for all $C\in S=\mi{ClPrefix}\cup S_1$, $\emptyset\neq \mi{preds}(C)\cap \tilde{\mbb{P}}\subseteq \{\tilde{p}_\mbbm{i}\}\cup \{\tilde{p}_\mbbm{j} \,|\, \mbbm{j}\in J\}$;
$\tilde{p}_\mbbm{i}(\bar{x})\geql \gu, \tilde{p}_\mbbm{i}(\bar{x})\gle \gu\not\in S=\mi{ClPrefix}\cup S_1$; 
(d) holds.

Concerning Table \ref{tab3}, for every form of $\theta$, $\mi{tcons}(\mi{ClPrefix})-\{\gz,\gu\}=\emptyset$;
by the induction hypothesis (e) for $\theta_1$ and $S_1$, $\mi{tcons}(S_1)-\{\gz,\gu\}=\mi{tcons}(\theta_1)-\{\gz,\gu\}$;
$\mi{tcons}(S)-\{\gz,\gu\}=\mi{tcons}(\mi{ClPrefix}\cup S_1)-\{\gz,\gu\}=(\mi{tcons}(\mi{ClPrefix})\cup \mi{tcons}(S_1))-\{\gz,\gu\}=
                           (\mi{tcons}(\mi{ClPrefix})-\{\gz,\gu\})\cup (\mi{tcons}(S_1)-\{\gz,\gu\})=\mi{tcons}(\theta_1)-\{\gz,\gu\}=\mi{tcons}(\theta)-\{\gz,\gu\}$; 
(e) holds.
\qed
\end{proof}

\subsection{Full proof of Lemma \ref{le1}}
\label{S7.2a}

\begin{proof}
By Lemma \ref{le111} for $n_\phi$ and $\phi$, there exists $\phi'\in \mi{Form}_{\mc L}$ such that (a--e) of Lemma \ref{le111} hold for $\phi'$, $\phi$, and $n_\phi$.
We distinguish three cases for $\phi'$.

Case 1:
$\phi'\in \{\gz\}\cup \overline{C}_{\mc L}$.
We put $J_\phi=\emptyset\subseteq_{\mc F} \{(n_\phi,j) \,|\, j\in \mbb{N}\}\subseteq \mbb{I}$ and $S_\phi=\{\square\}\subseteq_{\mc F} \mi{OrdCl}_{\mc L}$.

(a,b,d--f) can be proved straightforwardly.

Then, for every interpretation ${\mf A}^\#$ of ${\mc L}$,
${\mf A}^\#\not\models \phi'\in \{\gz\}\cup \overline{C}_{\mc L}$,
${\mf A}^\#\not\models \phi'\overset{\text{Lemma \ref{le111}(a)}}{\eqvl\!\!\eqvl\!\!\eqvl\!\!\eqvl\!\!\eqvl\!\!\eqvl\!\!\eqvl\!\!\eqvl\!\!\eqvl\!\!\eqvl\!\!\eqvl\!\!\eqvl\!\!\eqvl} \phi$,
${\mf A}^\#\not\models S_\phi=\{\square\}$;
trivially, 
there exists an interpretation ${\mf A}$ of ${\mc L}$ satisfying ${\mf A}\models \phi$ if and only if 
there exists an interpretation ${\mf A}'$ of ${\mc L}$ satisfying ${\mf A}'\models S_\phi$; 
${\mf A}={\mf A}'|_{\mc L}$;
(c) holds.

Case 2:
$\phi'=\gu$.
We put $J_\phi=\emptyset\subseteq_{\mc F} \{(n_\phi,j) \,|\, j\in \mbb{N}\}\subseteq \mbb{I}$ and $S_\phi=\emptyset\subseteq_{\mc F} \mi{OrdCl}_{\mc L}$.

(a,b,d--f) can be proved straightforwardly.

Then, for every interpretation ${\mf A}^\#$ of ${\mc L}$,
${\mf A}^\#\models \phi'=\gu$,
${\mf A}^\#\models \phi'\overset{\text{Lemma \ref{le111}(a)}}{\eqvl\!\!\eqvl\!\!\eqvl\!\!\eqvl\!\!\eqvl\!\!\eqvl\!\!\eqvl\!\!\eqvl\!\!\eqvl\!\!\eqvl\!\!\eqvl\!\!\eqvl\!\!\eqvl} \phi$,
${\mf A}^\#\models S_\phi=\emptyset$;
there exists an interpretation ${\mf A}$ of ${\mc L}$ satisfying ${\mf A}\models \phi$ if and only if 
there exists an interpretation ${\mf A}'$ of ${\mc L}$ satisfying ${\mf A}'\models S_\phi$; 
${\mf A}={\mf A}'={\mf A}'|_{\mc L}$;
(c) holds.

Case 3: 
$\phi'\not\in \{\gz,\gu\}\cup \overline{C}_{\mc L}$. 
We put $\bar{x}=\mi{varseq}(\phi')$, $\mi{vars}(\bar{x})=\mi{vars}(\mi{varseq}(\phi'))=\mi{vars}(\phi')$.
We have that (a--e) of Lemma \ref{le111} hold for $\phi'$, $\phi$, and $n_\phi$.
Then $\phi'\in \mi{Form}_{\mc L}-\{\gz,\gu\}$;
(c,d) of Lemma \ref{le111} hold for $\phi'$;
$|\bar{x}|\leq |\phi'|$.
We put $j_\mbbm{i}=0$ and $\mbbm{i}=(n_\phi,j_\mbbm{i})\in \{(n_\phi,j) \,|\, j\in \mbb{N}\}\subseteq \mbb{I}$.
Hence, $\tilde{p}_\mbbm{i}\in \tilde{\mbb{P}}$.
We put $\mi{ar}(\tilde{f}_0)=\mi{ar}(\tilde{p}_\mbbm{i})=|\bar{x}|$.
Then, by Lemma \ref{le11} for $n_\phi$ and $\phi'$, there exist $n_J\geq j_\mbbm{i}$, $J=\{(n_\phi,j) \,|\, j_\mbbm{i}+1\leq j\leq n_J\}\subseteq \{(n_\phi,j) \,|\, j\in \mbb{N}\}\subseteq \mbb{I}$, $\mbbm{i}\not\in J$, 
$S\subseteq_{\mc F} \mi{OrdCl}_{{\mc L}\cup \{\tilde{p}_\mbbm{i}\}\cup \{\tilde{p}_\mbbm{j} \,|\, \mbbm{j}\in J\}}$ satisfying that
(a--e) of Lemma \ref{le11} hold for $\phi'$.
We put $n_{J_\phi}=n_J$ and $J_\phi=\{(n_\phi,j) \,|\, j\leq n_{J_\phi}\}\subseteq_{\mc F} \{(n_\phi,j) \,|\, j\in \mbb{N}\}\subseteq \mbb{I}$.
Hence, 
\begin{alignat}{1}
\label{eq1k}
& J_\phi=\{(n_\phi,j) \,|\, j\leq n_{J_\phi}\}=\{(n_\phi,0)\}\cup \{(n_\phi,j) \,|\, 1\leq j\leq n_{J_\phi}\}= \\
\notag
& \phantom{J_\phi=\mbox{}}
         \{(n_\phi,j_\mbbm{i})\}\cup \{(n_\phi,j) \,|\, j_\mbbm{i}+1\leq j\leq n_J\}=\{\mbbm{i}\}\cup J, \\[1mm]
\label{eq1l}
& \{\mbbm{i}\}\cap J=\{(n_\phi,j_\mbbm{i})\}\cap \{(n_\phi,j) \,|\, j_\mbbm{i}+1\leq j\leq n_J\}=\emptyset.
\end{alignat}
We put $S_\phi=\{\tilde{p}_\mbbm{i}(\bar{x})\geql \gu\}\cup S\subseteq_{\mc F} \mi{OrdCl}_{{\mc L}\cup \{\tilde{p}_\mbbm{j} \,|\, \mbbm{j}\in J_\phi\}}$.
Note that $\tilde{p}_\mbbm{i}\in \tilde{\mbb{P}}$, $\mi{ar}(\tilde{p}_\mbbm{i})=|\bar{x}|$, $\tilde{\mbb{P}}\cap \mi{Pred}_{\mc L}=\emptyset$, $\tilde{p}_\mbbm{i}\not\in \mi{Pred}_{\mc L}$,
$\tilde{p}_\mbbm{i}(\bar{x})\in \mi{Atom}_{{\mc L}\cup \{\tilde{p}_\mbbm{i}\}}$,
$\tilde{p}_\mbbm{i}(\bar{x})\geql \gu\in \mi{OrdLit}_{{\mc L}\cup \{\tilde{p}_\mbbm{i}\}}$,
$\tilde{p}_\mbbm{i}(\bar{x})\leftrightarrow \phi'\in \mi{Form}_{{\mc L}\cup \{\tilde{p}_\mbbm{i}\}}$;
$\mi{preds}(\tilde{p}_\mbbm{i}(\bar{x})\geql \gu)=\{\tilde{p}_\mbbm{i}\}$, $\mi{preds}(S)\subseteq \mi{Pred}_{\mc L}\cup \{\tilde{p}_\mbbm{i}\}\cup \{\tilde{p}_\mbbm{j} \,|\, \mbbm{j}\in J\}$,
$\mi{preds}(S_\phi)=\mi{preds}(\{\tilde{p}_\mbbm{i}(\bar{x})\geql \gu\}\cup S)=\mi{preds}(\tilde{p}_\mbbm{i}(\bar{x})\geql \gu)\cup \mi{preds}(S)\subseteq
                    \mi{Pred}_{\mc L}\cup \{\tilde{p}_\mbbm{i}\}\cup \{\tilde{p}_\mbbm{j} \,|\, \mbbm{j}\in J\}=\mi{Pred}_{\mc L}\cup \{\tilde{p}_\mbbm{j} \,|\, \mbbm{j}\in \{\mbbm{i}\}\cup J\}\overset{\text{(\ref{eq1k})}}{=\!\!=}
                    \mi{Pred}_{\mc L}\cup \{\tilde{p}_\mbbm{j} \,|\, \mbbm{j}\in J_\phi\}$,
$S_\phi=\{\tilde{p}_\mbbm{i}(\bar{x})\geql \gu\}\cup S\subseteq_{\mc F} \mi{OrdCl}_{{\mc L}\cup \{\tilde{p}_\mbbm{j} \,|\, \mbbm{j}\in J_\phi\}}$.
\begin{equation}
\label{eq1m}
\{\tilde{p}_\mbbm{i}(\bar{x})\geql \gu\}\cap S\overset{\text{Lemma \ref{le11}(d)}}{=\!\!=\!\!=\!\!=\!\!=\!\!=\!\!=\!\!=\!\!=\!\!=\!\!=\!\!=\!\!=} \emptyset.
\end{equation}

(a,b,e,f) can be proved straightforwardly.

Let ${\mf A}=\big({\mc U}_{\mf A},\{f^{\mf A} \,|\, f\in \mi{Func}_{\mc L}\},\{p^{\mf A} \,|\, p\in \mi{Pred}_{\mc L}\}\big)$ be an interpretation of ${\mc L}$ such that ${\mf A}\models \phi$.
Then $\mi{ar}(\tilde{p}_\mbbm{i})=|\bar{x}|$ and $\tilde{p}_\mbbm{i}\not\in \mi{Pred}_{\mc L}$.
We define an expansion ${\mf A}^\#=\big({\mc U}_{\mf A},\{f^{\mf A} \,|\, f\in \mi{Func}_{\mc L}\},\{p^{\mf A} \,|\, p\in \mi{Pred}_{\mc L}\}\cup \{\tilde{p}_\mbbm{i}^{{\mf A}^\#}\}\big)$
of ${\mf A}$ to ${\mc L}\cup \{\tilde{p}_\mbbm{i}\}$ as follows:
\begin{alignat*}{1}
\tilde{p}_\mbbm{i}^{{\mf A}^\#}(u_1,\dots,u_{|\bar{x}|}) 
&= \left\{\begin{array}{ll}
          \|\phi'\|_e^{\mf A} &\ \text{\it if there exists}\ e\in {\mc S}_{\mf A}\ \text{\it such that}\ \|\bar{x}\|_e^{\mf A}=u_1,\dots,u_{|\bar{x}|}, \\[1mm]
          0                   &\ \text{\it else};
          \end{array}
   \right. \\[1mm]
&\phantom{\mbox{}=\mbox{}}
   u_1,\dots,u_{|\bar{x}|}\in {\mc U}_{\mf A}.
\end{alignat*}
We get that
${\mf A}\models \phi\overset{\text{Lemma \ref{le111}(a)}}{\eqvl\!\!\eqvl\!\!\eqvl\!\!\eqvl\!\!\eqvl\!\!\eqvl\!\!\eqvl\!\!\eqvl\!\!\eqvl\!\!\eqvl\!\!\eqvl\!\!\eqvl\!\!\eqvl} \phi'$,
${\mc U}_{{\mf A}^\#}={\mc U}_{\mf A}$;
for all $e\in {\mc S}_{{\mf A}^\#}={\mc S}_{\mf A}$,
$\mi{preds}(\phi')\subseteq \mi{Pred}_{\mc L}$,
$\|\tilde{p}_\mbbm{i}(\bar{x})\|_e^{{\mf A}^\#}=\tilde{p}_\mbbm{i}^{{\mf A}^\#}(\|\bar{x}\|_e^{{\mf A}^\#})=\tilde{p}_\mbbm{i}^{{\mf A}^\#}(\|\bar{x}\|_e^{\mf A})=
 \|\phi'\|_e^{\mf A}=\|\phi'\|_e^{{\mf A}^\#|_{\mc L}}=\|\phi'\|_e^{{\mf A}^\#}=1$,
\begin{alignat*}{1}
\|\tilde{p}_\mbbm{i}(\bar{x})\geql \gu\|_e^{{\mf A}^\#}
&= \|\tilde{p}_\mbbm{i}(\bar{x})\|_e^{{\mf A}^\#}\feql \|\gu\|_e^{{\mf A}^\#}=1\feql 1=1, \\[1mm]
\|\tilde{p}_\mbbm{i}(\bar{x})\leftrightarrow \phi'\|_e^{{\mf A}^\#}
&= (\|\tilde{p}_\mbbm{i}(\bar{x})\|_e^{{\mf A}^\#}\frightarrow \|\phi'\|_e^{{\mf A}^\#})\fwedge (\|\phi'\|_e^{{\mf A}^\#}\frightarrow \|\tilde{p}_\mbbm{i}(\bar{x})\|_e^{{\mf A}^\#})= \\
&\phantom{\mbox{}=\mbox{}}
   (\|\phi'\|_e^{{\mf A}^\#}\frightarrow \|\phi'\|_e^{{\mf A}^\#})\fwedge (\|\phi'\|_e^{{\mf A}^\#}\frightarrow \|\phi'\|_e^{{\mf A}^\#})=1,
\end{alignat*}
${\mf A}^\#\models_e \tilde{p}_\mbbm{i}(\bar{x})\geql \gu$,
${\mf A}^\#\models_e \tilde{p}_\mbbm{i}(\bar{x})\leftrightarrow \phi'$;
${\mf A}^\#\models \tilde{p}_\mbbm{i}(\bar{x})\geql \gu$,
${\mf A}^\#\models \tilde{p}_\mbbm{i}(\bar{x})\leftrightarrow \phi'$;
by Lemma \ref{le11}(b) for ${\mf A}^\#$, there exists an interpretation ${\mf A}'$ 
of ${\mc L}\cup \{\tilde{p}_\mbbm{j} \,|\, \mbbm{j}\in J_\phi\overset{\text{(\ref{eq1k})}}{=\!\!=} \{\mbbm{i}\}\cup J\}$ satisfying
${\mf A}'\models S$, ${\mf A}'|_{{\mc L}\cup \{\tilde{p}_\mbbm{i}\}}={\mf A}^\#$;
$\mi{preds}(\tilde{p}_\mbbm{i}(\bar{x})\geql \gu)\subseteq \mi{Pred}_{{\mc L}\cup \{\tilde{p}_\mbbm{i}\}}$,
${\mf A}'|_{{\mc L}\cup \{\tilde{p}_\mbbm{i}\}}={\mf A}^\#\models \tilde{p}_\mbbm{i}(\bar{x})\geql \gu$;
${\mf A}'\models S_\phi=\{\tilde{p}_\mbbm{i}(\bar{x})\geql \gu\}\cup S$, ${\mf A}'|_{\mc L}={\mf A}^\#|_{\mc L}={\mf A}$.

Let ${\mf A}'$ be an interpretation of ${\mc L}\cup \{\tilde{p}_\mbbm{j} \,|\, \mbbm{j}\in J_\phi\overset{\text{(\ref{eq1k})}}{=\!\!=} \{\mbbm{i}\}\cup J\}$ such that ${\mf A}'\models S_\phi$.
Then $\{\tilde{a}_\mbbm{i}\geql \gu\}, S\subseteq S_\phi$, ${\mf A}'\models \tilde{a}_\mbbm{i}\geql \gu$, ${\mf A}'\models S$;
by Lemma \ref{le11}(b), there exists an interpretation ${\mf A}^\#$ of ${\mc L}\cup \{\tilde{p}_\mbbm{i}\}$ satisfying ${\mf A}^\#\models \tilde{p}_\mbbm{i}(\bar{x})\leftrightarrow \phi'$,
${\mf A}^\#={\mf A}'|_{{\mc L}\cup \{\tilde{p}_\mbbm{i}\}}$;
$\mi{preds}(\tilde{p}_\mbbm{i}(\bar{x})\leftrightarrow \phi')\subseteq \mi{Pred}_{{\mc L}\cup \{\tilde{p}_\mbbm{i}\}}$,
${\mf A}'|_{{\mc L}\cup \{\tilde{p}_\mbbm{i}\}}={\mf A}^\#\models \tilde{p}_\mbbm{i}(\bar{x})\leftrightarrow \phi'$;
for all $e\in {\mc S}_{{\mf A}'}$,
\begin{equation*}
\|\tilde{p}_\mbbm{i}(\bar{x})\geql \gu\|_e^{{\mf A}'}=\|\tilde{p}_\mbbm{i}(\bar{x})\|_e^{{\mf A}'}\feql \|\gu\|_e^{{\mf A}^\#}=\|\tilde{p}_\mbbm{i}(\bar{x})\|_e^{{\mf A}'}\feql 1=1,
\end{equation*}
$\|\tilde{p}_\mbbm{i}(\bar{x})\|_e^{{\mf A}'}=1$,
\begin{equation*}
\|\tilde{p}_\mbbm{i}(\bar{x})\leftrightarrow \phi'\|_e^{{\mf A}'}=                         
(\|\tilde{p}_\mbbm{i}(\bar{x})\|_e^{{\mf A}'}\frightarrow \|\phi'\|_e^{{\mf A}'})\fwedge (\|\phi'\|_e^{{\mf A}'}\frightarrow \|\tilde{p}_\mbbm{i}(\bar{x})\|_e^{{\mf A}'})= 
(1\frightarrow \|\phi'\|_e^{{\mf A}^\#})\fwedge (\|\phi'\|_e^{{\mf A}^\#}\frightarrow 1)=1,
\end{equation*}
$1\frightarrow \|\phi'\|_e^{{\mf A}'}=1$, $\|\phi'\|_e^{{\mf A}'}=1$, ${\mf A}'\models_e \phi'$;
${\mf A}'\models \phi'\overset{\text{Lemma \ref{le111}(a)}}{\eqvl\!\!\eqvl\!\!\eqvl\!\!\eqvl\!\!\eqvl\!\!\eqvl\!\!\eqvl\!\!\eqvl\!\!\eqvl\!\!\eqvl\!\!\eqvl\!\!\eqvl\!\!\eqvl} \phi$.
We put ${\mf A}={\mf A}'|_{\mc L}$.
Hence, ${\mf A}'\models \phi$,
$\mi{preds}(\phi)\subseteq \mi{Pred}_{\mc L}$,
${\mf A}\models \phi$, ${\mf A}={\mf A}'|_{\mc L}$; 
(c) holds.

$|\bar{x}|\leq |\phi'|\underset{\text{Lemma \ref{le111}(b)}}{\in} O(|\phi|)$,
$|\tilde{f}_0(\bar{x})|=1+|\bar{x}|\in O(|\phi'|)\underset{\text{Lemma \ref{le111}(b)}}{\subseteq} O(|\phi|)$,
$|\{\tilde{p}_\mbbm{i}(\bar{x})\gle \gu\}|=3+|\bar{x}|\in O(|\phi'|)\underset{\text{Lemma \ref{le111}(b)}}{\subseteq} O(|\phi|)$,
$|S|\leq |S_\phi|=|\{\tilde{p}_\mbbm{i}(\bar{x})\geql \gu\}\cup S|\overset{\text{(\ref{eq1m})}}{=\!\!=} |\{\tilde{p}_\mbbm{i}(\bar{x})\geql \gu\}|+|S|=
 3+|\bar{x}|+|S|\underset{\text{Lemma \ref{le11}(c)}}{\leq} 3+|\bar{x}|+25\cdot |\phi'|\cdot (1+|\bar{x}|)\leq 3+|\phi'|+25\cdot |\phi'|\cdot (1+|\phi'|)\in 
 O(|\phi'|^2)\underset{\text{Lemma \ref{le111}(b)}}{\subseteq} O(|\phi|^2)$;
the translation of $\phi$ to $S_\phi$ uses the input $\phi$, the output $S_\phi$, auxiliary $\phi'$, $\tilde{f}_0(\bar{x})$, $\{\tilde{p}_\mbbm{i}(\bar{x})\geql \gu\}$, $S$;
by Lemma \ref{le111}(b), $\phi'$ can be built up from $\phi$ via a postorder traversal of $\phi$ with $\#{\mc O}(\phi)\in O(|\phi|)$;
the test $\phi'\not\in \{\gz,\gu\}\cup \overline{C}_{\mc L}$ is with $\#{\mc O}(\phi')\in O(1)$;
$\tilde{f}_0(\bar{x})$ can be built up from $\phi'$ via the left-right preorder traversal of $\phi'$ with $\#{\mc O}(\phi')\in O(|\phi'|)\underset{\text{Lemma \ref{le111}(b)}}{\subseteq} O(|\phi|)$;
$\{\tilde{p}_\mbbm{i}(\bar{x})\geql \gu\}$ can be built up from $\tilde{f}_0(\bar{x})$
with $\#{\mc O}(\tilde{f}_0(\bar{x}))\in O(|\{\tilde{p}_\mbbm{i}(\bar{x})\geql \gu\}|)\subseteq O(|\phi'|)\underset{\text{Lemma \ref{le111}(b)}}{\subseteq} O(|\phi|)$;
by Lemma \ref{le11}(c), $S$ can be built up from $\phi'$ and $\tilde{f}_0(\bar{x})$ via a preorder traversal of $\phi'$
with $\#{\mc O}(\phi',\tilde{f}_0(\bar{x}))\in O(|\phi'|\cdot (1+|\bar{x}|))\subseteq O(|\phi'|\cdot (1+|\phi'|))=O(|\phi'|^2)\underset{\text{Lemma \ref{le111}(b)}}{\subseteq} O(|\phi|^2)$;
$S_\phi$ can be built up from $\{\tilde{p}_\mbbm{i}(\bar{x})\geql \gu\}$ and $S$ by copying and concatenating with $\#{\mc O}(\{\tilde{p}_\mbbm{i}(\bar{x})\geql \gu\},S)\in O(|S_\phi|)\subseteq O(|\phi|^2)$;
the number of all elementary operations of the translation of $\phi$ to $S_\phi$ $\#{\mc O}(\phi)\in O(|\phi|^2)$;
by (\ref{eq00t}) for $n_\phi$, $\phi$, $\emptyset$, $\phi'$, $\tilde{f}_0(\bar{x})$, $\{\tilde{p}_\mbbm{i}(\bar{x})\geql \gu\}$, $S$, $S_\phi$, $q=6$, and $r=2$,
the time complexity of the translation of $\phi$ to $S_\phi$ is in $O(\#{\mc O}(\phi)\cdot (\log (1+n_\phi)+\log (\#{\mc O}(\phi)+|\phi|)))\subseteq O(|\phi|^2\cdot (\log (1+n_\phi)+\log |\phi|))$;
by (\ref{eq00s}) for $n_\phi$, $\phi$, $\emptyset$, $\phi'$, $\tilde{f}_0(\bar{x})$, $\{\tilde{p}_\mbbm{i}(\bar{x})\geql \gu\}$, $S$, $S_\phi$, $q=6$, and $r=2$,
the space complexity of the translation of $\phi$ to $S_\phi$ is in $O((\#{\mc O}(\phi)+|\phi|^2)\cdot (\log (1+n_\phi)+\log |\phi|))\subseteq O(|\phi|^2\cdot (\log (1+n_\phi)+\log |\phi|))$; 
(d) holds.

So, in all Cases 1--3, (a--f) hold.
\qed
\end{proof}

\subsection{Full proofs of the points (a,b,d--f) of Lemma \ref{le1}}
\label{S7.2b}

\begin{proof}
Case 1:
$\mi{card}(J_\phi)=\mi{card}(\emptyset)=0\leq 2\cdot |\phi|$; 
(a) holds.

$J_\phi=\emptyset$, $S_\phi=\{\square\}$; 
(b) holds.

$|\phi'|\underset{\text{Lemma \ref{le111}(b)}}{\in} O(|\phi|)$, $|S_\phi|=|\{\square\}|=0\in O(|\phi|^2)$;
the translation of $\phi$ to $S_\phi$ uses the input $\phi$, the output $S_\phi$, an auxiliary $\phi'$;
by Lemma \ref{le111}(b), $\phi'$ can be built up from $\phi$ via a postorder traversal of $\phi$ with $\#{\mc O}(\phi)\in O(|\phi|)$;
the test $\phi'\in \{\gz\}\cup \overline{C}_{\mc L}$ is with $\#{\mc O}(\phi')\in O(1)$;
$S_\phi$ can be built up from $\emptyset$ with $\#{\mc O}(\emptyset)\in O(1+|S_\phi|)=O(1)$;
the number of all elementary operations of the translation of $\phi$ to $S_\phi$ $\#{\mc O}(\phi)\in O(|\phi|)\subset O(|\phi|^2)$;
by (\ref{eq00t}) for $n_\phi$, $\phi$, $\emptyset$, $\phi'$, $S_\phi$, $q=3$, and $r=2$,
the time complexity of the translation of $\phi$ to $S_\phi$ is in $O(\#{\mc O}(\phi)\cdot (\log (1+n_\phi)+\log (\#{\mc O}(\phi)+|\phi|)))\subseteq O(|\phi|^2\cdot (\log (1+n_\phi)+\log |\phi|))$;
by (\ref{eq00s}) for $n_\phi$, $\phi$, $\emptyset$, $\phi'$, $S_\phi$, $q=3$, and $r=2$,
the space complexity of the translation of $\phi$ to $S_\phi$ is in $O((\#{\mc O}(\phi)+|\phi|^2)\cdot (\log (1+n_\phi)+\log |\phi|))\subseteq O(|\phi|^2\cdot (\log (1+n_\phi)+\log |\phi|))$; 
(d) holds.

$S_\phi=\{\square\}$; 
(e) holds trivially.

$\mi{tcons}(S_\phi)-\{\gz,\gu\}=\mi{tcons}(\{\square\})-\{\gz,\gu\}=\emptyset\subseteq \mi{tcons}(\phi)-\{\gz,\gu\}$; 
(f) holds.

Case 2:
$\mi{card}(J_\phi)=\mi{card}(\emptyset)=0\leq 2\cdot |\phi|$; 
(a) holds.

$J_\phi=S_\phi=\emptyset$; 
(b) holds.

$|\phi'|\underset{\text{Lemma \ref{le111}(b)}}{\in} O(|\phi|)$, $|S_\phi|=|\emptyset|=0\in O(|\phi|^2)$;
the translation of $\phi$ to $S_\phi$ uses the input $\phi$, the output $S_\phi$, an auxiliary $\phi'$;
by Lemma \ref{le111}(b), $\phi'$ can be built up from $\phi$ via a postorder traversal of $\phi$ with $\#{\mc O}(\phi)\in O(|\phi|)$;
the test $\phi'=\gu$ is with $\#{\mc O}(\phi')\in O(1)$;
$S_\phi$ can be built up from $\emptyset$ with $\#{\mc O}(\emptyset)\in O(1+|S_\phi|)=O(1)$;
the number of all elementary operations of the translation of $\phi$ to $S_\phi$ $\#{\mc O}(\phi)\in O(|\phi|)\subset O(|\phi|^2)$;
by (\ref{eq00t}) for $n_\phi$, $\phi$, $\emptyset$, $\phi'$, $S_\phi$, $q=3$, and $r=2$,
the time complexity of the translation of $\phi$ to $S_\phi$ is in $O(\#{\mc O}(\phi)\cdot (\log (1+n_\phi)+\log (\#{\mc O}(\phi)+|\phi|)))\subseteq O(|\phi|^2\cdot (\log (1+n_\phi)+\log |\phi|))$;
by (\ref{eq00s}) for $n_\phi$, $\phi$, $\emptyset$, $\phi'$, $S_\phi$, $q=3$, and $r=2$,
the space complexity of the translation of $\phi$ to $S_\phi$ is in $O((\#{\mc O}(\phi)+|\phi|^2)\cdot (\log (1+n_\phi)+\log |\phi|))\subseteq O(|\phi|^2\cdot (\log (1+n_\phi)+\log |\phi|))$; 
(d) holds.

$S_\phi=\emptyset$; 
(e) holds trivially.

$\mi{tcons}(S_\phi)-\{\gz,\gu\}=\mi{tcons}(\emptyset)-\{\gz,\gu\}=\emptyset\subseteq \mi{tcons}(\phi)-\{\gz,\gu\}$; 
(f) holds.

Case 3:
$\mi{card}(J_\phi)\overset{\text{(\ref{eq1k})}}{=\!\!=} \mi{card}(\{\mbbm{i}\}\cup J)\overset{\text{(\ref{eq1l})}}{=\!\!=} \mi{card}(\{\mbbm{i}\})+\mi{card}(J)=
                                                        1+\mi{card}(J)\underset{\text{Lemma \ref{le11}(a)}}{\leq} 1+|\phi'|-1\underset{\text{Lemma \ref{le111}(b)}}{\leq} 2\cdot |\phi|$; 
(a) holds.

$J_\phi\overset{\text{(\ref{eq1k})}}{=\!\!=} \{\mbbm{i}\}\cup J\neq \emptyset$, $S_\phi=\{\tilde{p}_\mbbm{i}(\bar{x})\geql \gu\}\cup S\neq \emptyset$,
$\square\not\in \{\tilde{p}_\mbbm{i}(\bar{x})\geql \gu\}$;
for all $C\in S$, by Lemma \ref{le11}(d), 
$\mi{preds}(C)\cap \tilde{\mbb{P}}\neq \emptyset$, $\mi{preds}(C)\cap \tilde{\mbb{P}}\subseteq \mi{preds}(C)$, $\mi{preds}(C)\neq \mi{preds}(\square)=\emptyset$, $C\neq \square$;
$\square\not\in S$;
$\square\not\in S_\phi=\{\tilde{p}_\mbbm{i}(\bar{x})\geql \gu\}\cup S$; 
(b) holds.

$\emptyset\neq \mi{preds}(\tilde{p}_\mbbm{i}(\bar{x})\geql \gu)\cap \tilde{\mbb{P}}=\{\tilde{p}_\mbbm{i}\}\cap \tilde{\mbb{P}}=\{\tilde{p}_\mbbm{i}\}\subseteq 
                                                                                    \{\tilde{p}_\mbbm{j} \,|\, \mbbm{j}\in J_\phi\overset{\text{(\ref{eq1k})}}{=\!\!=} \{\mbbm{i}\}\cup J\}$;
by Lemma \ref{le11}(d), for all $C\in S$, 
$\emptyset\neq \mi{preds}(C)\cap \tilde{\mbb{P}}\subseteq \{\tilde{p}_\mbbm{i}\}\cup \{\tilde{p}_\mbbm{j} \,|\, \mbbm{j}\in J\}=
                                                          \{\tilde{p}_\mbbm{j} \,|\, \mbbm{j}\in J_\phi\overset{\text{(\ref{eq1k})}}{=\!\!=} \{\mbbm{i}\}\cup J\}$; 
for all $C\in S_\phi=\{\tilde{p}_\mbbm{i}(\bar{x})\geql \gu\}\cup S$, $\emptyset\neq \mi{preds}(C)\cap \tilde{\mbb{P}}\subseteq \{\tilde{p}_\mbbm{j} \,|\, \mbbm{j}\in J_\phi\}$; 
(e) holds.

$\mi{tcons}(S_\phi)-\{\gz,\gu\}=\mi{tcons}(\{\tilde{p}_\mbbm{i}(\bar{x})\geql \gu\}\cup S)-\{\gz,\gu\}=(\mi{tcons}(\tilde{p}_\mbbm{i}(\bar{x})\geql \gu)\cup \mi{tcons}(S))-\{\gz,\gu\}=
 (\mi{tcons}(\tilde{p}_\mbbm{i}(\bar{x})\geql \gu)-\{\gz,\gu\})\cup (\mi{tcons}(S)-\{\gz,\gu\})\overset{\text{Lemma \ref{le11}(e)}}{\eqvl\!\!\eqvl\!\!\eqvl\!\!\eqvl\!\!\eqvl\!\!\eqvl\!\!\eqvl\!\!\eqvl\!\!\eqvl\!\!\eqvl\!\!\eqvl\!\!\eqvl\!\!\eqvl}
 \mi{tcons}(\phi')-\{\gz,\gu\}\underset{\text{Lemma \ref{le111}(e)}}{\subseteq} \mi{tcons}(\phi)-\{\gz,\gu\}$; 
(f) holds.
\qed
\end{proof}

\subsection{Full proof of Corollary \ref{cor12}}
\label{S7.3}

\begin{proof}
We put $\Gamma=\{J \,|\, J\subseteq_{\mc F} \mbb{I}\}$ and $\Lambda=\{S \,|\, S\subseteq_{\mc F} \mi{OrdCl}_{{\mc L}\cup \tilde{\mbb{P}}}\}$.
We have that ${\mc L}$ is a countable first-order language, and $\mbb{I}$ and $\tilde{\mbb{P}}$ are countably infinite.
Then ${\mc L}\cup \tilde{\mbb{P}}$ is a countable first-order language;
$\mi{Form}_{{\mc L}\cup \tilde{\mbb{P}}}$, $\mi{Atom}_{{\mc L}\cup \tilde{\mbb{P}}}$, $\mi{QAtom}_{{\mc L}\cup \tilde{\mbb{P}}}$,
$\mi{Pow}_{{\mc L}\cup \tilde{\mbb{P}}}$, $\mi{Conj}_{{\mc L}\cup \tilde{\mbb{P}}}$, $\mi{OrdLit}_{{\mc L}\cup \tilde{\mbb{P}}}$, $\mi{OrdCl}_{{\mc L}\cup \tilde{\mbb{P}}}$, 
$\Lambda$, $\Gamma$, $\Gamma\times \Lambda$ are countably infinite;
there exists a well order $\worder\subseteq (\Gamma\times \Lambda)^2$.
Let $\emptyset\neq K\subseteq \Gamma\times \Lambda$.
By $\mi{least}(K)\in K$ we denote the least element of $K$ with respect to $\worder$.
Let $(J,S)\in \Gamma\times \Lambda$, $\theta\in \mi{Form}_{\mc L}$, $n_\theta\in \mbb{N}$. 
$(J,S)$ is a clausal translation of $\theta$ with respect to $n_\theta$ iff 
either $J=\emptyset$, or there exists $n_J$ satisfying $J=\{(n_\theta,j) \,|\, j\leq n_J\}$; 
$J\subseteq \{(n_\theta,j) \,|\, j\in \mbb{N}\}\subseteq \mbb{I}$, 
$S\subseteq \mi{OrdCl}_{{\mc L}\cup \{\tilde{p}_\mbbm{j} \,|\, \mbbm{j}\in J\}}$ satisfying that
(a--f) of Lemma \ref{le1} hold for $J$, $\theta$, $S$, and $n_\theta$.
We put
\begin{equation*}
K_{n_\theta}^\theta=\{(J,S) \,|\, (J,S)\in \Gamma\times \Lambda\ \text{\it is a clausal translation of}\ \theta\ \text{\it with respect to}\ n_\theta\}.
\end{equation*}
We have that $\mi{Form}_{\mc L}$ is countable.
Then $T\subseteq \mi{Form}_{\mc L}$ is countable, and
there exist $\gamma\leq \omega$ and a sequence $\delta : \gamma\longrightarrow T$ of $T$.
We put $n_\alpha=n_0+\alpha\geq n_0$ and $(J_\alpha,S_\alpha)=\mi{least}(K_{n_\alpha}^{\delta(\alpha)})\in \Gamma\times \Lambda$, $\alpha<\gamma$.
Note that for all $\alpha<\gamma$, 
$\delta(\alpha)\in T\subseteq \mi{Form}_{\mc L}$;
by Lemma \ref{le1} for $n_\alpha$ and $\delta(\alpha)$, there exist either $J_{\delta(\alpha)}=\emptyset$, or $n_{J_{\delta(\alpha)}}$, $J_{\delta(\alpha)}=\{(n_\alpha,j) \,|\, j\leq n_{J_{\delta(\alpha)}}\}$,
$J_{\delta(\alpha)}\subseteq_{\mc F} \{(n_\alpha,j) \,|\, j\in \mbb{N}\}\subseteq \mbb{I}$, 
$S_{\delta(\alpha)}\subseteq_{\mc F} \mi{OrdCl}_{{\mc L}\cup \{\tilde{p}_\mbbm{j} \,|\, \mbbm{j}\in J_{\delta(\alpha)}\}}$ satisfying that
(a--f) of Lemma \ref{le1} hold for $J_{\delta(\alpha)}$, $\delta(\alpha)$, $S_{\delta(\alpha)}$, and $n_\alpha$;
$(J_{\delta(\alpha)},S_{\delta(\alpha)})\in \Gamma\times \Lambda$ is a clausal translation of $\delta(\alpha)$ with respect to $n_\alpha$;
$(J_{\delta(\alpha)},S_{\delta(\alpha)})\in K_{n_\alpha}^{\delta(\alpha)}\neq \emptyset$;
$(J_\alpha,S_\alpha)=\mi{least}(K_{n_\alpha}^{\delta(\alpha)})\in K_{n_\alpha}^{\delta(\alpha)}\subseteq \Gamma\times \Lambda$;
$(J_\alpha,S_\alpha)$ is a clausal translation of $\delta(\alpha)$ with respect to $n_\alpha$;
either $J_\alpha=\emptyset$, or there exists $n_{J_\alpha}$ satisfying $J_\alpha=\{(n_\alpha,j) \,|\, j\leq n_{J_\alpha}\}$;
$J_\alpha\subseteq \{(n_\alpha,j) \,|\, j\in \mbb{N}\}\subseteq \mbb{I}$,
$S_\alpha\subseteq \mi{OrdCl}_{{\mc L}\cup \{\tilde{p}_\mbbm{j} \,|\, \mbbm{j}\in J_\alpha\}}$ satisfying that
(a--f) of Lemma \ref{le1} hold for $J_\alpha$, $\delta(\alpha)$, $S_\alpha$, and $n_\alpha$.
Hence, for all $\alpha<\alpha'<\gamma$, $n_\alpha=n_0+\alpha<n_{\alpha'}=n_0+\alpha'$;
\begin{equation}
\label{eq2a}
\text{for all}\ \alpha<\alpha'<\gamma,\ J_\alpha\cap J_{\alpha'}=\{(n_\alpha,j) \,|\, j\in \mbb{N}\}\cap \{(n_{\alpha'},j) \,|\, j\in \mbb{N}\}=\emptyset.
\end{equation}
We put 
\begin{alignat*}{1}
J_T &= \left\{\begin{array}{ll}
              \emptyset                        &\ \text{\it if there exists}\ \alpha^*<\gamma\ \text{\it such that}\ S_{\alpha^*}=\{\square\}, \\[1mm]
              \bigcup_{\alpha<\gamma} J_\alpha &\ \text{\it else};
              \end{array}
       \right. \\[1mm]
S_T &= \left\{\begin{array}{ll}   
              \{\square\}                      &\ \text{\it if there exists}\ \alpha^*<\gamma\ \text{\it such that}\ S_{\alpha^*}=\{\square\}, \\[1mm]
              \bigcup_{\alpha<\gamma} S_\alpha &\ \text{\it else}.
              \end{array}   
       \right.
\end{alignat*}
We distinguish two cases for $\gamma$.

Case 1:
There exists $\alpha^*<\gamma$ such that $S_{\alpha^*}=\{\square\}$.
Then $J_T=\emptyset\subseteq_{\mc F} \{(i,j) \,|\, i\geq n_0, j\in \mbb{N}\}\subseteq \mbb{I}$, $\mi{card}(J_T)=\mi{card}(\emptyset)=0\leq 2\cdot |T|$,
$S_T=\{\square\}\subseteq_{\mc F} \mi{OrdCl}_{\mc L}$, $|S_T|=|\{\square\}|=0\in O(|T|^2)$.

$J_T=\emptyset$, $S_T=\{\square\}$; 
(a) holds.

For every interpretation ${\mf A}^\#$ of ${\mc L}$, ${\mf A}^\#\not\models S_{\alpha^*}=\{\square\}$;
by Lemma \ref{le1}(c) for $\delta(\alpha^*)$ and $S_{\alpha^*}$, 
there exists an interpretation ${\mf A}$ of ${\mc L}$ satisfying ${\mf A}\models \delta(\alpha^*)$ if and only if 
there exists an interpretation ${\mf A}'$ of ${\mc L}$ satisfying ${\mf A}'\models S_{\alpha^*}$; 
${\mf A}={\mf A}'|_{\mc L}$;
for every interpretation ${\mf A}^\#$ of ${\mc L}$, ${\mf A}^\#\not\models \delta(\alpha^*)$, $\delta(\alpha^*)\in T$, ${\mf A}^\#\not\models T$, ${\mf A}^\#\not\models S_T=\{\square\}$; 
trivially, 
there exists an interpretation ${\mf A}$ of ${\mc L}$ satisfying ${\mf A}\models T$ if and only if 
there exists an interpretation ${\mf A}'$ of ${\mc L}$ satisfying ${\mf A}'\models S_T$; 
${\mf A}={\mf A}'|_{\mc L}$; 
(b) holds.

$S_T=\{\square\}$; 
(d) holds trivially.

$\mi{tcons}(S_T)-\{\gz,\gu\}=\mi{tcons}(\{\square\})-\{\gz,\gu\}=\emptyset\subseteq \mi{tcons}(T)-\{\gz,\gu\}$; 
(e) holds.

Case 2:
For all $\alpha<\gamma$, $S_\alpha\neq \{\square\}$.
Then, for all $\alpha<\gamma$, $J_\alpha\subseteq \{(n_\alpha,j) \,|\, j\in \mbb{N}\}$; 
$J_T=\bigcup_{\alpha<\gamma} J_\alpha\subseteq \bigcup_{\alpha<\gamma} \{(n_\alpha,j) \,|\, j\in \mbb{N}\}\subseteq \{(i,j) \,|\, i\geq n_0, j\in \mbb{N}\}\subseteq \mbb{I}$,
$S_T=\bigcup_{\alpha<\gamma} S_\alpha\subseteq \mi{OrdCl}_{{\mc L}\cup \{\tilde{p}_\mbbm{j} \,|\, \mbbm{j}\in J_T\}}$.

For all $\alpha<\gamma$, 
either $\square\not\in S_\alpha=\emptyset$, 
or $S_\alpha\neq \emptyset, \{\square\}$; 
by Lemma \ref{le1}(b), $\square\not\in S_\alpha$; 
$\square\not\in S_\alpha$; 
$\square\not\in S_T=\bigcup_{\alpha<\gamma} S_\alpha$.
We get two cases for $\gamma$.

Case 2.1:
There exists $\alpha^*<\gamma$ such that $S_{\alpha^*}\neq \emptyset$.
Then $S_{\alpha^*}\neq \{\square\}$;
by Lemma \ref{le1}(b) for $J_{\alpha^*}$ and $S_{\alpha^*}$, $J_{\alpha^*}\neq \emptyset$, $J_{\alpha^*}\subseteq J_T$, $J_T\neq \emptyset$, $S_{\alpha^*}\subseteq S_T$, $\square\not\in S_T\neq \emptyset$;
(a) holds.

Case 2.2:
For all $\alpha<\gamma$, $S_\alpha=\emptyset$.
Then, for all $\alpha<\gamma$, $J_\alpha\overset{\text{Lemma \ref{le1}(b)}}{=\!\!=\!\!=\!\!=\!\!=\!\!=\!\!=\!\!=\!\!=\!\!=\!\!=\!\!=\!\!=} \emptyset$;
$J_T=\bigcup_{\alpha<\gamma} J_\alpha=\emptyset$, $S_T=\bigcup_{\alpha<\gamma} S_\alpha=\emptyset$;
(a) holds.

So, in both Cases 2.1 and 2.2, (a) holds.

Let ${\mf A}=\big({\mc U}_{\mf A},\{f^{\mf A} \,|\, f\in \mi{Func}_{\mc L}\},\{p^{\mf A} \,|\, p\in \mi{Pred}_{\mc L}\}\big)$ be an interpretation of ${\mc L}$ such that ${\mf A}\models T$.
Then, for all $\alpha<\gamma$,
$\delta(\alpha)\in T$, ${\mf A}\models \delta(\alpha)$; 
by Lemma \ref{le1}(c), there exists an interpretation ${\mf A}_\alpha$ of ${\mc L}\cup \{\tilde{p}_\mbbm{j} \,|\, \mbbm{j}\in J_\alpha\}$ satisfying 
${\mf A}_\alpha\models S_\alpha$, ${\mf A}_\alpha|_{\mc L}={\mf A}$;
for all $\alpha<\gamma$, $\{\tilde{p}_\mbbm{j} \,|\, \mbbm{j}\in J_\alpha\}\subseteq \tilde{\mbb{P}}$;
$(\bigcup_{\alpha<\gamma} \{\tilde{p}_\mbbm{j} \,|\, \mbbm{j}\in J_\alpha\})\cap \mi{Pred}_{\mc L}=\tilde{\mbb{P}}\cap \mi{Pred}_{\mc L}=\emptyset$;
for all $\alpha<\alpha'<\gamma$, $\{\tilde{p}_\mbbm{j} \,|\, \mbbm{j}\in J_\alpha\}\cap \{\tilde{p}_\mbbm{j} \,|\, \mbbm{j}\in J_{\alpha'}\}\overset{\text{(\ref{eq2a})}}{=\!\!=} \emptyset$.
We define an expansion
\begin{equation*}
{\mf A}'=\big({\mc U}_{\mf A},\{f^{\mf A} \,|\, f\in \mi{Func}_{\mc L}\},\{p^{\mf A} \,|\, p\in \mi{Pred}_{\mc L}\}\cup 
                                                                         \bigcup_{\alpha<\gamma} \{\tilde{p}_\mbbm{j}^{{\mf A}_\alpha} \,|\, \mbbm{j}\in J_\alpha\}\big)
\end{equation*}
of ${\mf A}$ to ${\mc L}\cup \{\tilde{p}_\mbbm{j} \,|\, \mbbm{j}\in J_T=\bigcup_{\alpha<\gamma} J_\alpha\}$.
We get that for all $\alpha<\gamma$, 
${\mf A}_\alpha|_{\mc L}={\mf A}$,
${\mc U}_{{\mf A}_\alpha}={\mc U}_{\mf A}$,
$\mi{preds}(S_\alpha)\subseteq \mi{Pred}_{{\mc L}\cup \{\tilde{p}_\mbbm{j} \,|\, \mbbm{j}\in J_\alpha\}}$,
\begin{alignat*}{1}
& {\mf A}'|_{{\mc L}\cup \{\tilde{p}_\mbbm{j} \,|\, \mbbm{j}\in J_\alpha\}}= \\
& \big({\mc U}_{\mf A},\{f^{\mf A} \,|\, f\in \mi{Func}_{\mc L}\},\{p^{\mf A} \,|\, p\in \mi{Pred}_{\mc L}\}\cup \{\tilde{p}_\mbbm{j}^{{\mf A}_\alpha} \,|\, \mbbm{j}\in J_\alpha\}\big)= \\
& \big({\mc U}_{{\mf A}_\alpha},\{f^{{\mf A}_\alpha} \,|\, f\in \mi{Func}_{\mc L}\},\{p^{{\mf A}_\alpha} \,|\, p\in \mi{Pred}_{\mc L}\cup \{\tilde{p}_\mbbm{j} \,|\, \mbbm{j}\in J_\alpha\}\}\big)= \\
& {\mf A}_\alpha\models S_\alpha;
\end{alignat*}
${\mf A}'\models S_T=\bigcup_{\alpha<\gamma} S_\alpha$, 
${\mf A}'|_{\mc L}={\mf A}$.

Let ${\mf A}'$ be an interpretation of ${\mc L}\cup \{\tilde{p}_\mbbm{j} \,|\, \mbbm{j}\in J_T=\bigcup_{\alpha<\gamma} J_\alpha\}$ such that ${\mf A}'\models S_T$.
Then, for all $\alpha<\gamma$, 
$S_\alpha\subseteq S_T$, ${\mf A}'\models S_\alpha$,
$\mi{preds}(S_\alpha)\subseteq \mi{Pred}_{{\mc L}\cup \{\tilde{p}_\mbbm{j} \,|\, \mbbm{j}\in J_\alpha\}}$,
${\mf A}'|_{{\mc L}\cup \{\tilde{p}_\mbbm{j} \,|\, \mbbm{j}\in J_\alpha\}}\models S_\alpha$;
by Lemma \ref{le1}(c), there exists an interpretation ${\mf A}_\alpha$ of ${\mc L}$ satisfying ${\mf A}_\alpha\models \delta(\alpha)$, ${\mf A}_\alpha={\mf A}'|_{\mc L}$;
$\mi{preds}(\delta(\alpha))\subseteq \mi{Pred}_{\mc L}$,
${\mf A}'|_{\mc L}={\mf A}_\alpha\models \delta(\alpha)$. 
We put ${\mf A}={\mf A}'|_{\mc L}$.
We get that for all $\alpha<\gamma$, ${\mf A}\models \delta(\alpha)$; 
${\mf A}\models T=\{\delta(\alpha) \,|\, \alpha<\gamma\}$, ${\mf A}={\mf A}'|_{\mc L}$; 
(b) holds.

Let $\alpha<\alpha'<\gamma$.
We get two cases for $S_\alpha$ and $S_{\alpha'}$.

Case 2.3:
$S_\alpha=\emptyset$ or $S_{\alpha'}=\emptyset$.
Then $S_\alpha\cap S_{\alpha'}=\emptyset$.

Case 2.4:
$S_\alpha, S_{\alpha'}\neq \emptyset$.
Then $S_\alpha\neq \{\square\}$;
by Lemma \ref{le1}(e), for all $C\in S_\alpha$, $\emptyset\neq \mi{preds}(C)\cap \tilde{\mbb{P}}\subseteq \{\tilde{p}_\mbbm{j} \,|\, \mbbm{j}\in J_\alpha\}$;
$S_{\alpha'}\neq \{\square\}$;
by Lemma \ref{le1}(e) for $S_{\alpha'}$ and $J_{\alpha'}$, for all $C\in S_{\alpha'}$, $\emptyset\neq \mi{preds}(C)\cap \tilde{\mbb{P}}\subseteq \{\tilde{p}_\mbbm{j} \,|\, \mbbm{j}\in J_{\alpha'}\}$;
for all $C\in S_\alpha$ and $C'\in S_{\alpha'}$,
$(\mi{preds}(C)\cap \tilde{\mbb{P}})\cap (\mi{preds}(C')\cap \tilde{\mbb{P}})=
 \{\tilde{p}_\mbbm{j} \,|\, \mbbm{j}\in J_\alpha\}\cap \{\tilde{p}_\mbbm{j} \,|\, \mbbm{j}\in J_{\alpha'}\}\overset{\text{(\ref{eq2a})}}{=\!\!=} \emptyset$,
$\mi{preds}(C)\cap \tilde{\mbb{P}}, \mi{preds}(C')\cap \tilde{\mbb{P}}\neq \emptyset$, 
$\mi{preds}(C)\cap \tilde{\mbb{P}}\neq \mi{preds}(C')\cap \tilde{\mbb{P}}$, $\mi{preds}(C)\neq \mi{preds}(C')$, $C\neq C'$;
$S_\alpha\cap S_{\alpha'}=\emptyset$.

So, in both Cases 2.3 and 2.4, $S_\alpha\cap S_{\alpha'}=\emptyset$;
\begin{equation}
\label{eq2b}
\text{for all}\ \alpha<\alpha'<\gamma,\ S_\alpha\cap S_{\alpha'}=\emptyset.
\end{equation}

Let $T\subseteq_{\mc F} \mi{Form}_{\mc L}$.
Then $\gamma<\omega$,
$J_T=\bigcup_{\alpha<\gamma} J_\alpha\subseteq_{\mc F} \{(i,j) \,|\, i\geq n_0, j\in \mbb{N}\}\subseteq \mbb{I}$,
$\mi{card}(J_T)=\mi{card}(\bigcup_{\alpha<\gamma} J_\alpha)\overset{\text{(\ref{eq2a})}}{=\!\!=} \sum_{\alpha<\gamma} \mi{card}(J_\alpha)\underset{\text{Lemma \ref{le1}(a)}}{\leq} 
                \sum_{\alpha<\gamma} 2\cdot |\delta(\alpha)|=2\cdot \sum_{\alpha<\gamma} |\delta(\alpha)|=2\cdot |T|$;
$S_T=\bigcup_{\alpha<\gamma} S_\alpha\subseteq_{\mc F} \mi{OrdCl}_{{\mc L}\cup \{\tilde{p}_\mbbm{j} \,|\, \mbbm{j}\in J_T\}}$,
$|S_T|=|\bigcup_{\alpha<\gamma} S_\alpha|\overset{\text{(\ref{eq2b})}}{=\!\!=} \sum_{\alpha<\gamma} |S_\alpha|\underset{\text{Lemma \ref{le1}(d)}}{\in} 
       O(\sum_{\alpha<\gamma} |\delta(\alpha)|^2)=O((\sum_{\alpha<\gamma} |\delta(\alpha)|)^2)=O(|T|^2)$.

Let $S_T=\bigcup_{\alpha<\gamma} S_\alpha\neq \emptyset$.
Then there exists $\alpha^*<\gamma$ satisfying $S_{\alpha^*}\neq \emptyset, \{\square\}$;
by Lemma \ref{le1}(b) for $J_{\alpha^*}$ and $S_{\alpha^*}$, $J_{\alpha^*}\neq \emptyset$, $J_{\alpha^*}\subseteq J_T$, $J_T\neq \emptyset$;
for all $C\in S_T=\bigcup_{\alpha<\gamma} S_\alpha$,
there exists $\alpha^*<\gamma$ satisfying $C\in S_{\alpha^*}\neq \emptyset, \{\square\}$;
by Lemma \ref{le1}(e) for $S_{\alpha^*}$ and $J_{\alpha^*}$, 
$\emptyset\neq \mi{preds}(C)\cap \tilde{\mbb{P}}\subseteq \{\tilde{p}_\mbbm{j} \,|\, \mbbm{j}\in J_{\alpha^*}\}\subseteq \{\tilde{p}_\mbbm{j} \,|\, \mbbm{j}\in J_T\}$; 
(d) holds.

$\mi{tcons}(S_T)-\{\gz,\gu\}=\mi{tcons}(\bigcup_{\alpha<\gamma} S_\alpha)-\{\gz,\gu\}=(\bigcup_{\alpha<\gamma} \mi{tcons}(S_\alpha))-\{\gz,\gu\}=
                             \bigcup_{\alpha<\gamma} \mi{tcons}(S_\alpha)-\{\gz,\gu\}\underset{\text{Lemma \ref{le1}(f)}}{\subseteq} 
                             \bigcup_{\alpha<\gamma} \mi{tcons}(\delta(\alpha))-\{\gz,\gu\}=(\bigcup_{\alpha<\gamma} \mi{tcons}(\delta(\alpha)))-\{\gz,\gu\}=\mi{tcons}(T)-\{\gz,\gu\}$; 
(e) holds.

Let $T\subseteq_{\mc F} \mi{Form}_{\mc L}$.
Then $\gamma<\omega$;
we get in both Cases 1 and 2 that $J_T\subseteq_{\mc F} \{(i,j) \,|\, i\geq n_0, j\in \mbb{N}\}\subseteq \mbb{I}$, $\mi{card}(J_T)\leq 2\cdot |T|$,
$S_T\subseteq_{\mc F} \mi{OrdCl}_{{\mc L}\cup \{\tilde{p}_\mbbm{j} \,|\, \mbbm{j}\in J_T\}}$, $|S_T|\in O(|T|^2)$;
the translation of $T$ to $S_T$ uses the input $T$ and the output $S_T$;
for all $\alpha<\gamma$, 
by Lemma \ref{le1}(d), the number of all elementary operations of the translation of $\delta(\alpha)$ to $S_\alpha$ is in $O(|\delta(\alpha)|^2)$;
the time complexity of the translation of $\delta(\alpha)$ to $S_\alpha$ is in $O(|\delta(\alpha)|^2\cdot (\log (1+n_\alpha)+\log |\delta(\alpha)|))$;
the translation of $T$ to $S_T$ uses a constant number of auxiliary data structures of size in $O(1)$ and data structures of size in $O(\log (1+n_\alpha)+\log |\delta(\alpha)|)$ at the $\alpha$th stage,
including {\it index generator}, values of which are of the form $(n_\alpha,j)\in \mbb{I}$,
$j\leq n_{J_\alpha}=\mi{card}(J_\alpha)-1<\mi{card}(J_\alpha)\underset{\text{Lemma \ref{le1}(a)}}{\leq} 2\cdot |\delta(\alpha)|$;
the translation of $T$ to $S_T$ executes a constant number of all auxiliary elementary operations on auxiliary data structures with the time complexity in $O(\log (1+n_\alpha)+\log |\delta(\alpha)|)$ at the $\alpha$th stage, 
including the test $S_\alpha=\{\square\}$;
the translation of $T$ to $S_T$ also executes the union of the partial output $\bigcup_{\beta<\alpha} S_\beta$, $S_\beta\neq \{\square\}$, and $S_\alpha$ at the $\alpha$th stage, 
including appending $S_\alpha\neq \emptyset, \{\square\}$, $|S_\alpha|\geq 1$, to $\bigcup_{\beta<\alpha} S_\beta$, $S_\beta\neq \{\square\}$, 
which uses the input $S_\alpha$ and the output $S_\alpha$ (a copy) with $\#{\mc O}(S_\alpha)\in O(|S_\alpha|)\underset{\text{Lemma \ref{le1}(d)}}{\subseteq} O(|\delta(\alpha)|^2)$;
by (\ref{eq00t}) for $n_\alpha$, $S_\alpha$, $\emptyset$, $S_\alpha$, $q=2$, and $r=1$,
the time complexity is in $O(\#{\mc O}(S_\alpha)\cdot (\log (1+n_\alpha)+\log (\#{\mc O}(S_\alpha)+|S_\alpha|)))\subseteq O(|\delta(\alpha)|^2\cdot (\log (1+n_\alpha)+\log |\delta(\alpha)|))$;
by (\ref{eq00s}) for $n_\alpha$, $S_\alpha$, $\emptyset$, $S_\alpha$, $q=2$, and $r=1$,
the space complexity is in $O((\#{\mc O}(S_\alpha)+|S_\alpha|)\cdot (\log (1+n_\alpha)+\log (1+|S_\alpha|)))\subseteq O(|\delta(\alpha)|^2\cdot (\log (1+n_\alpha)+\log |\delta(\alpha)|))$;  
the number of all elementary operations of the translation of $T$ to $S_T$ at the $\alpha$th stage is in $O(|\delta(\alpha)|^2)$;
the time complexity of the translation of $T$ to $S_T$ at the $\alpha$th stage is in $O(|\delta(\alpha)|^2\cdot (\log (1+n_\alpha)+\log |\delta(\alpha)|))$;
the total number of all elementary operations of the translation of $T$ to $S_T$ is in $O(\sum_{\alpha<\gamma} |\delta(\alpha)|^2)=O((\sum_{\alpha<\gamma} |\delta(\alpha)|)^2)=O(|T|^2)$;
$\mi{card}(T)=\gamma=\sum_{\alpha<\gamma} 1\leq |T|=\sum_{\alpha<\gamma} |\delta(\alpha)|$, $n_\alpha=n_0+\alpha<n_0+\gamma\leq n_0+|T|$, $|\delta(\alpha)|\leq |T|=\sum_{\alpha<\gamma} |\delta(\alpha)|$;
the total time complexity of the translation of $T$ to $S_T$ is in
\begin{alignat*}{1} 
& \bigO\left(\sum_{\alpha<\gamma} |\delta(\alpha)|^2\cdot (\log (1+n_\alpha)+\log |\delta(\alpha)|)\right)\subseteq \\
& \bigO\left(\sum_{\alpha<\gamma} |\delta(\alpha)|^2\cdot (\log (1+n_0+|T|)+\log (1+|T|))\right)= \\
& \bigO\left(\left(\sum_{\alpha<\gamma} |\delta(\alpha)|\right)^2\cdot (\log (1+n_0+|T|)+\log (1+|T|))\right)= \\
& O(|T|^2\cdot \log (1+n_0+|T|));
\end{alignat*}
(c) holds.

So, in both Cases 1 and 2, (a--e) hold.
\qed
\end{proof}

\subsection{Full proof of Theorem \ref{T1}} 
\label{S7.4a}

\begin{proof}
By Lemma \ref{le111} for $n_0$ and $\phi$, there exists $\phi'\in \mi{Form}_{\mc L}$ such that (a--e) of Lemma \ref{le111} hold for $\phi'$, $\phi$, and $n_0$;
by Corollary \ref{cor12} for $n_0+1$, there exist $J_T\subseteq \{(i,j) \,|\, i\geq n_0+1, j\in \mbb{N}\}\subseteq \mbb{I}$ and
$S_T\subseteq \mi{OrdCl}_{{\mc L}\cup \{\tilde{p}_\mbbm{j} \,|\, \mbbm{j}\in J_T\}}$ satisfying that (a--e) of Corollary \ref{cor12} hold for $n_0+1$.
We distinguish three cases for $\phi'$.

Case 1: 
$\phi'\in \{\gz\}\cup \overline{C}_{\mc L}$.
We put $J_T^\phi=J_T\subseteq \{(i,j) \,|\, i\geq n_0+1, j\in \mbb{N}\}\subset \{(i,j) \,|\, i\geq n_0, j\in \mbb{N}\}\subseteq \mbb{I}$ and
$S_T^\phi=S_T\subseteq \mi{OrdCl}_{{\mc L}\cup \{\tilde{p}_\mbbm{j} \,|\, \mbbm{j}\in J_T^\phi=J_T\}}$.

Then, for every interpretation ${\mf A}^\#$ of ${\mc L}$,
${\mf A}^\#\not\models \phi'\in \{\gz\}\cup \overline{C}_{\mc L}$,
${\mf A}^\#\not\models \phi'\overset{\text{Lemma \ref{le111}(a)}}{\eqvl\!\!\eqvl\!\!\eqvl\!\!\eqvl\!\!\eqvl\!\!\eqvl\!\!\eqvl\!\!\eqvl\!\!\eqvl\!\!\eqvl\!\!\eqvl\!\!\eqvl\!\!\eqvl} \phi$;
by Corollary \ref{cor12}(b),
there exists an interpretation ${\mf A}$ for ${\mc L}$ satisfying ${\mf A}\models T$, ${\mf A}\not\models \phi$ if and only if 
there exists an interpretation ${\mf A}'$ for ${\mc L}\cup \{\tilde{p}_\mbbm{j} \,|\, \mbbm{j}\in J_T^\phi=J_T\}$ satisfying ${\mf A}'\models S_T^\phi=S_T$; 
${\mf A}={\mf A}'|_{\mc L}$;
(i) holds.

(iii,iv) can be proved straightforwardly.

Case 2:
$\phi'=\gu$.
We put $J_T^\phi=\emptyset\subseteq \{(i,j) \,|\, i\geq n_0, j\in \mbb{N}\}\subseteq \mbb{I}$ and $S_T^\phi=\{\square\}\subseteq \mi{OrdCl}_{\mc L}$.

Then, for every interpretation ${\mf A}^\#$ of ${\mc L}$,
${\mf A}^\#\models \phi'=\gu$,
${\mf A}^\#\models \phi'\overset{\text{Lemma \ref{le111}(a)}}{\eqvl\!\!\eqvl\!\!\eqvl\!\!\eqvl\!\!\eqvl\!\!\eqvl\!\!\eqvl\!\!\eqvl\!\!\eqvl\!\!\eqvl\!\!\eqvl\!\!\eqvl\!\!\eqvl} \phi$,
${\mf A}^\#\not\models S_T^\phi=\{\square\}$;
trivially, 
there exists an interpretation ${\mf A}$ of ${\mc L}$ satisfying ${\mf A}\models T$, ${\mf A}\not\models \phi$ if and only if 
there exists an interpretation ${\mf A}'$ of ${\mc L}$ satisfying ${\mf A}'\models S_T^\phi$; 
${\mf A}={\mf A}'|_{\mc L}$;
(i) holds.

(iii,iv) can be proved straightforwardly.

Case 3: 
$\phi'\not\in \{\gz,\gu\}\cup \overline{C}_{\mc L}$.
We put $\bar{x}=\mi{varseq}(\phi')$, $\mi{vars}(\bar{x})=\mi{vars}(\mi{varseq}(\phi'))=\mi{vars}(\phi')$.
We have that (a--e) of Lemma \ref{le111} hold for $\phi'$, $\phi$, and $n_0$.
Then $\phi'\in \mi{Form}_{\mc L}-\{\gz,\gu\}$;
(c,d) of Lemma \ref{le111} hold for $\phi'$;
$\forall \bar{x}\, \phi'\in \mi{Form}_{\mc L}-\{\gz,\gu\}$; 
(c,d) of Lemma \ref{le111} hold for $\forall \bar{x}\, \phi'$;
$\mi{vars}(\forall \bar{x}\, \phi')=\mi{vars}(\bar{x})\cup \mi{vars}(\phi')=\mi{vars}(\bar{x})$,
$|\bar{x}|\leq |\phi'|\leq |\forall \bar{x}\, \phi'|$.
We put $j_\mbbm{i}=0$ and $\mbbm{i}=(n_0,j_\mbbm{i})\in \{(n_0,j) \,|\, j\in \mbb{N}\}\subseteq \mbb{I}$.
Hence, $\tilde{p}_\mbbm{i}\in \tilde{\mbb{P}}$.
We put $\mi{ar}(\tilde{f}_0)=\mi{ar}(\tilde{p}_\mbbm{i})=|\bar{x}|$.
Then, by Lemma \ref{le11} for $n_0$ and $\forall \bar{x}\, \phi'$, there exist $n_J\geq j_\mbbm{i}$, $J=\{(n_0,j) \,|\, j_\mbbm{i}+1\leq j\leq n_J\}\subseteq \{(n_0,j) \,|\, j\in \mbb{N}\}\subseteq \mbb{I}$, $\mbbm{i}\not\in J$,
$S\subseteq_{\mc F} \mi{OrdCl}_{{\mc L}\cup \{\tilde{p}_\mbbm{i}\}\cup \{\tilde{p}_\mbbm{j} \,|\, \mbbm{j}\in J\}}$ satisfying that
(a--e) of Lemma \ref{le11} hold for $\forall \bar{x}\, \phi'$.
We put $J_T^\phi=\{\mbbm{i}\}\cup J\cup J_T\subseteq \{(i,j) \,|\, i\geq n_0, j\in \mbb{N}\}\subseteq \mbb{I}$.
Note that $\mbbm{i}\in \{(n_0,j) \,|\, j\in \mbb{N}\}$, $J\subseteq \{(n_0,j) \,|\, j\in \mbb{N}\}$, $J_T\subseteq \{(i,j) \,|\, i\geq n_0+1, j\in \mbb{N}\}\subset \{(i,j) \,|\, i\geq n_0, j\in \mbb{N}\}$,
$J_T^\phi=\{\mbbm{i}\}\cup J\cup J_T\subseteq \{(i,j) \,|\, i\geq n_0, j\in \mbb{N}\}\subseteq \mbb{I}$;
$\mbbm{i}\not\in J$, $(\{\mbbm{i}\}\cup J)\cap J_T=\{(n_0,j) \,|\, j\in \mbb{N}\}\cap \{(i,j) \,|\, i\geq n_0+1, j\in \mbb{N}\}=\emptyset$;
\begin{equation}
\label{eq2c}
\{\mbbm{i}\}, J, J_T\ \text{are pairwise disjoint}.
\end{equation}
We put $S_T^\phi=\{\tilde{p}_\mbbm{i}(\bar{x})\gle \gu\}\cup S\cup S_T\subseteq \mi{OrdCl}_{{\mc L}\cup \{\tilde{p}_\mbbm{j} \,|\, \mbbm{j}\in J_T^\phi\}}$.
Note that $\tilde{p}_\mbbm{i}\in \tilde{\mbb{P}}$, $\mi{ar}(\tilde{p}_\mbbm{i})=|\bar{x}|$, $\tilde{\mbb{P}}\cap \mi{Pred}_{\mc L}=\emptyset$, $\tilde{p}_\mbbm{i}\not\in \mi{Pred}_{\mc L}$,
$\tilde{p}_\mbbm{i}(\bar{x})\in \mi{Atom}_{{\mc L}\cup \{\tilde{p}_\mbbm{i}\}}$,
$\tilde{p}_\mbbm{i}(\bar{x})\gle \gu\in \mi{OrdLit}_{{\mc L}\cup \{\tilde{p}_\mbbm{i}\}}$,
$\tilde{p}_\mbbm{i}(\bar{x})\leftrightarrow \forall \bar{x}\, \phi'\in \mi{Form}_{{\mc L}\cup \{\tilde{p}_\mbbm{i}\}}$;
$\mi{preds}(\tilde{p}_\mbbm{i}(\bar{x})\gle \gu)=\{\tilde{p}_\mbbm{i}\}$, $\mi{preds}(S)\subseteq \mi{Pred}_{\mc L}\cup \{\tilde{p}_\mbbm{i}\}\cup \{\tilde{p}_\mbbm{j} \,|\, \mbbm{j}\in J\}$,
$\mi{preds}(S_T)\subseteq \mi{Pred}_{\mc L}\cup \{\tilde{p}_\mbbm{j} \,|\, \mbbm{j}\in J_T\}$,
$\mi{preds}(S_T^\phi)=\mi{preds}(\{\tilde{p}_\mbbm{i}(\bar{x})\gle \gu\}\cup S\cup S_T)=\mi{preds}(\tilde{p}_\mbbm{i}(\bar{x})\gle \gu)\cup \mi{preds}(S)\cup \mi{preds}(S_T)\subseteq
                      \mi{Pred}_{\mc L}\cup \{\tilde{p}_\mbbm{i}\}\cup \{\tilde{p}_\mbbm{j} \,|\, \mbbm{j}\in J\}\cup \{\tilde{p}_\mbbm{j} \,|\, \mbbm{j}\in J_T\}=
                      \mi{Pred}_{\mc L}\cup \{\tilde{p}_\mbbm{j} \,|\, \mbbm{j}\in \{\mbbm{i}\}\cup J\cup J_T\}=\mi{Pred}_{\mc L}\cup \{\tilde{p}_\mbbm{j} \,|\, \mbbm{j}\in J_T^\phi\}$,
$S_T^\phi=\{\tilde{p}_\mbbm{i}(\bar{x})\gle \gu\}\cup S\cup S_T\subseteq \mi{OrdCl}_{{\mc L}\cup \{\tilde{p}_\mbbm{j} \,|\, \mbbm{j}\in J_T^\phi\}}$.
It can be proved that
\begin{equation}
\label{eq2d}
\{\tilde{p}_\mbbm{i}(\bar{x})\gle \gu\}, S, S_T\ \text{are pairwise disjoint}.
\end{equation}

Let ${\mf A}=\big({\mc U}_{\mf A},\{f^{\mf A} \,|\, f\in \mi{Func}_{\mc L}\},\{p^{\mf A} \,|\, p\in \mi{Pred}_{\mc L}\}\big)$ be an interpretation of ${\mc L}$ such that 
${\mf A}\models T$ and ${\mf A}\not\models \phi$.
Then, by Corollary \ref{cor12}(b), there exists an interpretation ${\mf A}_T$ of ${\mc L}\cup \{\tilde{p}_\mbbm{j} \,|\, \mbbm{j}\in J_T\}$ satisfying 
${\mf A}_T\models S_T$, ${\mf A}_T|_{\mc L}={\mf A}$; 
$\mi{vars}(\bar{x})=\mi{vars}(\phi')$;
$\forall \bar{x}\, \phi'$ is closed;
${\mf A}\not\models \phi\overset{\text{Lemma \ref{le111}(a)}}{\eqvl\!\!\eqvl\!\!\eqvl\!\!\eqvl\!\!\eqvl\!\!\eqvl\!\!\eqvl\!\!\eqvl\!\!\eqvl\!\!\eqvl\!\!\eqvl\!\!\eqvl\!\!\eqvl} \phi'$,
${\mf A}\not\models \forall \bar{x}\, \phi'$, $\|\forall \bar{x}\, \phi'\|^{\mf A}<1$;
$\mi{ar}(\tilde{p}_\mbbm{i})=|\bar{x}|$, $\tilde{p}_\mbbm{i}\not\in \mi{Pred}_{\mc L}$.
We define an expansion ${\mf A}^\#=\big({\mc U}_{\mf A},\{f^{\mf A} \,|\, f\in \mi{Func}_{\mc L}\},\{p^{\mf A} \,|\, p\in \mi{Pred}_{\mc L}\}\cup \{\tilde{p}_\mbbm{i}^{{\mf A}^\#}\}\big)$
of ${\mf A}$ to ${\mc L}\cup \{\tilde{p}_\mbbm{i}\}$ as follows:
\begin{equation*}
\tilde{p}_\mbbm{i}^{{\mf A}^\#}(u_1,\dots,u_{|\bar{x}|})=\|\forall \bar{x}\, \phi'\|^{\mf A},\ u_1,\dots,u_{|\bar{x}|}\in {\mc U}_{\mf A}.
\end{equation*}
Hence, ${\mc U}_{{\mf A}^\#}={\mc U}_{\mf A}$;
for all $e\in {\mc S}_{{\mf A}^\#}={\mc S}_{\mf A}$,
$\mi{preds}(\forall \bar{x}\, \phi')\subseteq \mi{Pred}_{\mc L}$,
$\|\tilde{p}_\mbbm{i}(\bar{x})\|_e^{{\mf A}^\#}=\tilde{p}_\mbbm{i}^{{\mf A}^\#}(\|\bar{x}\|_e^{{\mf A}^\#})=\|\forall \bar{x}\, \phi'\|^{\mf A}=
 \|\forall \bar{x}\, \phi'\|^{{\mf A}^\#|_{\mc L}}=\|\forall \bar{x}\, \phi'\|^{{\mf A}^\#}<1$,
\begin{alignat*}{1}
\|\tilde{p}_\mbbm{i}(\bar{x})\gle \gu\|_e^{{\mf A}^\#}
&= \|\tilde{p}_\mbbm{i}(\bar{x})\|_e^{{\mf A}^\#}\fle \|\gu\|_e^{{\mf A}^\#}=\|\tilde{p}_\mbbm{i}(\bar{x})\|_e^{{\mf A}^\#}\fle 1=1, \\[1mm]
\|\tilde{p}_\mbbm{i}(\bar{x})\leftrightarrow \forall \bar{x}\, \phi'\|_e^{{\mf A}^\#}
&= (\|\tilde{p}_\mbbm{i}(\bar{x})\|_e^{{\mf A}^\#}\frightarrow \|\forall \bar{x}\, \phi'\|^{{\mf A}^\#})\fwedge (\|\forall \bar{x}\, \phi'\|^{{\mf A}^\#}\frightarrow \|\tilde{p}_\mbbm{i}(\bar{x})\|_e^{{\mf A}^\#})= \\
&\phantom{\mbox{}=\mbox{}}
   (\|\forall \bar{x}\, \phi'\|^{{\mf A}^\#}\frightarrow \|\forall \bar{x}\, \phi'\|^{{\mf A}^\#})\fwedge (\|\forall \bar{x}\, \phi'\|^{{\mf A}^\#}\frightarrow \|\forall \bar{x}\, \phi'\|^{{\mf A}^\#})=1,
\end{alignat*}
${\mf A}^\#\models_e \tilde{p}_\mbbm{i}(\bar{x})\gle \gu$,
${\mf A}^\#\models_e \tilde{p}_\mbbm{i}(\bar{x})\leftrightarrow \forall \bar{x}\, \phi'$;
${\mf A}^\#\models \tilde{p}_\mbbm{i}(\bar{x})\gle \gu$,
${\mf A}^\#\models \tilde{p}_\mbbm{i}(\bar{x})\leftrightarrow \forall \bar{x}\, \phi'$;
by Lemma \ref{le11}(b) for ${\mf A}^\#$, there exists an interpretation ${\mf A}_\phi$ of ${\mc L}\cup \{\tilde{p}_\mbbm{i}\}\cup \{\tilde{p}_\mbbm{j} \,|\, \mbbm{j}\in J\}$ satisfying 
${\mf A}_\phi\models S$, ${\mf A}_\phi|_{{\mc L}\cup \{\tilde{p}_\mbbm{i}\}}={\mf A}^\#$;
$\mi{preds}(\tilde{p}_\mbbm{i}(\bar{x})\gle \gu)\subseteq \mi{Pred}_{{\mc L}\cup \{\tilde{p}_\mbbm{i}\}}$,
${\mf A}_\phi|_{{\mc L}\cup \{\tilde{p}_\mbbm{i}\}}={\mf A}^\#\models \tilde{p}_\mbbm{i}(\bar{x})\gle \gu$;
$\tilde{p}_\mbbm{i}\not\in \mi{Pred}_{\mc L}$,
$\{\tilde{p}_\mbbm{j} \,|\, \mbbm{j}\in J\}, \{\tilde{p}_\mbbm{j} \,|\, \mbbm{j}\in J_T\}\subseteq \tilde{\mbb{P}}$,
$(\{\tilde{p}_\mbbm{j} \,|\, \mbbm{j}\in J\}\cup \{\tilde{p}_\mbbm{j} \,|\, \mbbm{j}\in J_T\})\cap \mi{Pred}_{\mc L}=\tilde{\mbb{P}}\cap \mi{Pred}_{\mc L}=\emptyset$;
by (\ref{eq2c}), $\{\tilde{p}_\mbbm{i}\}$, $\{\tilde{p}_\mbbm{j} \,|\, \mbbm{j}\in J\}$, $\{\tilde{p}_\mbbm{j} \,|\, \mbbm{j}\in J_T\}$ are pairwise disjoint.
We define an expansion 
\begin{alignat*}{1}
{\mf A}'
&= \big({\mc U}_{\mf A},\{f^{\mf A} \,|\, f\in \mi{Func}_{\mc L}\},
        \{p^{\mf A} \,|\, p\in \mi{Pred}_{\mc L}\}\cup \\
&\phantom{\mbox{}=\big({\mc U}_{\mf A},\{f^{\mf A} \,|\, f\in \mi{Func}_{\mc L}\},\mbox{}}
        \{\tilde{p}_\mbbm{j}^{{\mf A}_\phi} \,|\, \mbbm{j}\in \{\mbbm{i}\}\cup J\}\cup \{\tilde{p}_\mbbm{j}^{{\mf A}_T} \,|\, \mbbm{j}\in J_T\}\big)
\end{alignat*}
of ${\mf A}$ to ${\mc L}\cup \{\tilde{p}_\mbbm{j} \,|\, \mbbm{j}\in J_T^\phi=\{\mbbm{i}\}\cup J\cup J_T\}$.
We get that
${\mf A}_\phi|_{{\mc L}\cup \{\tilde{p}_\mbbm{i}\}}\models \tilde{p}_\mbbm{i}(\bar{x})\gle \gu$;
${\mf A}_\phi|_{\mc L}={\mf A}^\#|_{\mc L}={\mf A}$,
${\mc U}_{{\mf A}_\phi}={\mc U}_{\mf A}$,
$\mi{preds}(S)\subseteq \mi{Pred}_{{\mc L}\cup \{\tilde{p}_\mbbm{i}\}\cup \{\tilde{p}_\mbbm{j} \,|\, \mbbm{j}\in J\}}$,
\begin{alignat*}{1}
& {\mf A}'|_{{\mc L}\cup \{\tilde{p}_\mbbm{i}\}\cup \{\tilde{p}_\mbbm{j} \,|\, \mbbm{j}\in J\}}= \\
& \big({\mc U}_{\mf A},\{f^{\mf A} \,|\, f\in \mi{Func}_{\mc L}\},\{p^{\mf A} \,|\, p\in \mi{Pred}_{\mc L}\}\cup \{\tilde{p}_\mbbm{j}^{{\mf A}_\phi} \,|\, \mbbm{j}\in \{\mbbm{i}\}\cup J\}\big)= \\
& \big({\mc U}_{{\mf A}_\phi},\{f^{{\mf A}_\phi} \,|\, f\in \mi{Func}_{\mc L}\},\{p^{{\mf A}_\phi} \,|\, p\in \mi{Pred}_{\mc L}\}\cup \{\tilde{p}_\mbbm{j}^{{\mf A}_\phi} \,|\, \mbbm{j}\in \{\mbbm{i}\}\cup J\}\big)= \\
& {\mf A}_\phi\models S;
\end{alignat*}
${\mf A}_T|_{\mc L}={\mf A}$,
${\mc U}_{{\mf A}_T}={\mc U}_{\mf A}$,
$\mi{preds}(S_T)\subseteq \mi{Pred}_{{\mc L}\cup \{\tilde{p}_\mbbm{j} \,|\, \mbbm{j}\in J_T\}}$,
\begin{alignat*}{1}
& {\mf A}'|_{{\mc L}\cup \{\tilde{p}_\mbbm{j} \,|\, \mbbm{j}\in J_T\}}= \\
& \big({\mc U}_{\mf A},\{f^{\mf A} \,|\, f\in \mi{Func}_{\mc L}\},\{p^{\mf A} \,|\, p\in \mi{Pred}_{\mc L}\}\cup \{\tilde{p}_\mbbm{j}^{{\mf A}_T} \,|\, \mbbm{j}\in J_T\}\big)= \\
& \big({\mc U}_{{\mf A}_T},\{f^{{\mf A}_T} \,|\, f\in \mi{Func}_{\mc L}\},\{p^{{\mf A}_T} \,|\, p\in \mi{Pred}_{\mc L}\}\cup \{\tilde{p}_\mbbm{j}^{{\mf A}_T} \,|\, \mbbm{j}\in J_T\}\big)= \\
& {\mf A}_T\models S_T;
\end{alignat*}
${\mf A}'\models S_T^\phi=\{\tilde{p}_\mbbm{i}(\bar{x})\gle \gu\}\cup S\cup S_T$, ${\mf A}'|_{\mc L}={\mf A}$.

Let ${\mf A}'$ be an interpretation of ${\mc L}\cup \{\tilde{p}_\mbbm{j} \,|\, \mbbm{j}\in J_T^\phi=\{\mbbm{i}\}\cup J\cup J_T\}$ such that ${\mf A}'\models S_T^\phi$.
Then $\{\tilde{p}_\mbbm{i}(\bar{x})\gle \gu\}, S, S_T\subseteq S_T^\phi$, ${\mf A}'\models \tilde{p}_\mbbm{i}(\bar{x})\gle \gu$, ${\mf A}'\models S$, ${\mf A}'\models S_T$;
by Corollary \ref{cor12}(b), there exists an interpretation ${\mf A}_T$ of ${\mc L}$ satisfying ${\mf A}_T\models T$, ${\mf A}_T={\mf A}'|_{\mc L}$; 
$\mi{preds}(T)\subseteq \mi{Pred}_{\mc L}$, 
${\mf A}'|_{\mc L}={\mf A}_T\models T$;
by Lemma \ref{le11}(b), there exists an interpretation ${\mf A}^\#$ of ${\mc L}\cup \{\tilde{p}_\mbbm{i}\}$ satisfying 
${\mf A}^\#\models \tilde{p}_\mbbm{i}(\bar{x})\leftrightarrow \forall \bar{x}\, \phi'$, ${\mf A}^\#={\mf A}'|_{{\mc L}\cup \{\tilde{p}_\mbbm{i}\}}$;
$\mi{preds}(\tilde{p}_\mbbm{i}(\bar{x})\leftrightarrow \forall \bar{x}\, \phi')\subseteq \mi{Pred}_{{\mc L}\cup \{\tilde{p}_\mbbm{i}\}}$,
${\mf A}'|_{{\mc L}\cup \{\tilde{p}_\mbbm{i}\}}={\mf A}^\#\models \tilde{p}_\mbbm{i}(\bar{x})\leftrightarrow \forall \bar{x}\, \phi'$;
for all $e\in {\mc S}_{{\mf A}'}$,
\begin{equation*}
\|\tilde{p}_\mbbm{i}(\bar{x})\gle \gu\|_e^{{\mf A}'}=\|\tilde{p}_\mbbm{i}(\bar{x})\|_e^{{\mf A}'}\fle \|\gu\|_e^{{\mf A}^\#}=\|\tilde{p}_\mbbm{i}(\bar{x})\|_e^{{\mf A}'}\fle 1=1,
\end{equation*}
$\|\tilde{p}_\mbbm{i}(\bar{x})\|_e^{{\mf A}'}<1$,
\begin{equation*}
\|\tilde{p}_\mbbm{i}(\bar{x})\leftrightarrow \forall \bar{x}\, \phi'\|_e^{{\mf A}'}=
(\|\tilde{p}_\mbbm{i}(\bar{x})\|_e^{{\mf A}'}\frightarrow \|\forall \bar{x}\, \phi'\|^{{\mf A}'})\fwedge (\|\forall \bar{x}\, \phi'\|^{{\mf A}'}\frightarrow \|\tilde{p}_\mbbm{i}(\bar{x})\|_e^{{\mf A}'})=1,
\end{equation*}
$\|\forall \bar{x}\, \phi'\|^{{\mf A}'}\frightarrow \|\tilde{p}_\mbbm{i}(\bar{x})\|_e^{{\mf A}'}=1$, $\|\forall \bar{x}\, \phi'\|^{{\mf A}'}\leq \|\tilde{p}_\mbbm{i}(\bar{x})\|_e^{{\mf A}'}<1$;
${\mf A}'\not\models \forall \bar{x}\, \phi'$,
${\mf A}'\not\models \phi'\overset{\text{Lemma \ref{le111}(a)}}{\eqvl\!\!\eqvl\!\!\eqvl\!\!\eqvl\!\!\eqvl\!\!\eqvl\!\!\eqvl\!\!\eqvl\!\!\eqvl\!\!\eqvl\!\!\eqvl\!\!\eqvl\!\!\eqvl} \phi$.
We put ${\mf A}={\mf A}'|_{\mc L}$.
Hence, ${\mf A}\models T$, 
${\mf A}'\not\models \phi$,
$\mi{preds}(\phi)\subseteq \mi{Pred}_{\mc L}$,
${\mf A}\not\models \phi$, 
${\mf A}={\mf A}'|_{\mc L}$; 
(i) holds.

Let $T\subseteq_{\mc F} \mi{Form}_{\mc L}$.
Then $\mbbm{i}\in \{(n_0,j) \,|\, j\in \mbb{N}\}$, $J\subseteq_{\mc F} \{(n_0,j) \,|\, j\in \mbb{N}\}\subseteq \mbb{I}$, $|\bar{x}|\leq |\phi'|\underset{\text{Lemma \ref{le111}(b)}}{\in} O(|\phi|)$,
$\mi{card}(J)\underset{\text{Lemma \ref{le11}(a)}}{\leq} |\forall \bar{x}\, \phi'|-1<|\forall \bar{x}\, \phi'|=2\cdot |\bar{x}|+|\phi'|\leq 3\cdot |\phi'|\in O(|\phi'|)\underset{\text{Lemma \ref{le111}(b)}}{\subseteq} O(|\phi|)$,
$|S|, |\forall \bar{x}\, \phi'|\cdot (1+|\bar{x}|)\underset{\text{Lemma \ref{le11}(c)}}{\leq} 25\cdot |\forall \bar{x}\, \phi'|\cdot (1+|\bar{x}|)\leq 25\cdot 3\cdot |\phi'|\cdot 2\cdot |\phi'|\in 
O(|\phi'|^2)\underset{\text{Lemma \ref{le111}(b)}}{\subseteq} O(|\phi|^2)$;
by Corollary \ref{cor12}(c), $J_T\subseteq_{\mc F} \{(i,j) \,|\, i\geq n_0+1, j\in \mbb{N}\}\subset \{(i,j) \,|\, i\geq n_0, j\in \mbb{N}\}\subseteq \mbb{I}$, 
$\mi{card}(J_T)\leq 2\cdot |T|\in O(|T|)$,
$S_T\subseteq_{\mc F} \mi{OrdCl}_{{\mc L}\cup \{\tilde{p}_\mbbm{j} \,|\, \mbbm{j}\in J_T\}}$, $|S_T|\in O(|T|^2)$;
$J_T^\phi=\{\mbbm{i}\}\cup J\cup J_T\subseteq_{\mc F} \{(i,j) \,|\, i\geq n_0, j\in \mbb{N}\}\subseteq \mbb{I}$,
$\mi{card}(J_T^\phi)=\mi{card}(\{\mbbm{i}\}\cup J\cup J_T)\overset{\text{(\ref{eq2c})}}{=\!\!=} \mi{card}(\{\mbbm{i}\})+\mi{card}(J)+\mi{card}(J_T)=1+\mi{card}(J)+\mi{card}(J_T)\in O(|\phi|+|T|)$,
$S_T^\phi=\{\tilde{p}_\mbbm{i}(\bar{x})\gle \gu\}\cup S\cup S_T\subseteq_{\mc F} \mi{OrdCl}_{{\mc L}\cup \{\tilde{p}_\mbbm{j} \,|\, \mbbm{j}\in J_T^\phi\}}$,
$|S_T^\phi|=|\{\tilde{p}_\mbbm{i}(\bar{x})\gle \gu\}\cup S\cup S_T|\overset{\text{(\ref{eq2d})}}{=\!\!=} |\{\tilde{p}_\mbbm{i}(\bar{x})\gle \gu\}|+|S|+|S_T|=3+|\bar{x}|+|S|+|S_T|\leq 
 4\cdot |\phi'|+|S|+|S_T|\underset{\text{Lemma \ref{le111}(b)}}{\subseteq}\in O(|\phi|^2+|T|^2)$;
the translation of $\phi$ and $T$ to $S_T^\phi$ uses the input $\phi$, $T$, the output $S_T^\phi$, 
auxiliary $\phi'$, $\tilde{f}_0(\bar{x})$, $\forall \bar{x}\, \phi'$, $\{\tilde{p}_\mbbm{i}(\bar{x})\gle \gu\}$, $S$, $S_T$;
by Lemma \ref{le111}(b), $\phi'$ can be built up from $\phi$ via a postorder traversal of $\phi$ with $\#{\mc O}_1(\phi)\in O(|\phi|)$;
the test $\phi'\not\in \{\gz,\gu\}\cup \overline{C}_{\mc L}$ is with $\#{\mc O}_2(\phi')\in O(1)$;
$|\tilde{f}_0(\bar{x})|=1+|\bar{x}|\in O(|\phi'|)\underset{\text{Lemma \ref{le111}(b)}}{\subseteq} O(|\phi|)$,
$\tilde{f}_0(\bar{x})$ can be built up from $\phi'$ via the left-right preorder traversal of $\phi'$ with $\#{\mc O}_3(\phi')\in O(|\phi'|)\underset{\text{Lemma \ref{le111}(b)}}{\subseteq} O(|\phi|)$;
$\forall \bar{x}\, \phi'$ can be built up from $\phi'$ and $\tilde{f}_0(\bar{x})$ with $\#{\mc O}_4(\phi',\tilde{f}_0(\bar{x}))\in O(|\forall \bar{x}\, \phi'|)\subseteq O(|\phi|)$;
$|\{\tilde{p}_\mbbm{i}(\bar{x})\gle \gu\}|=3+|\bar{x}|\in O(|\phi'|)\underset{\text{Lemma \ref{le111}(b)}}{\subseteq} O(|\phi|)$,
$\{\tilde{p}_\mbbm{i}(\bar{x})\gle \gu\}$ can be built up from $\tilde{f}_0(\bar{x})$ with $\#{\mc O}_5(\tilde{f}_0(\bar{x}))\in O(|\{\tilde{p}_\mbbm{i}(\bar{x})\gle \gu\}|)\subseteq O(|\phi|)$;
by Lemma \ref{le11}(c), $S$ can be built up from $\forall \bar{x}\, \phi'$ and $\tilde{f}_0(\bar{x})$ via a preorder traversal of $\forall \bar{x}\, \phi'$ 
with $\#{\mc O}_6(\forall \bar{x}\, \phi',\tilde{f}_0(\bar{x}))\in O(|\forall \bar{x}\, \phi'|\cdot (1+|\bar{x}|))\subseteq O(|\phi|^2)$;
by Corollary \ref{cor12}(c), the number of all elementary operations of the translation of $T$ to $S_T$ is in $O(|T|^2)$;
the time complexity of the translation of $T$ to $S_T$ is in $O(|T|^2\cdot \log (1+n_0+|T|))$;
$S_T^\phi$ can be built up from $\{\tilde{p}_\mbbm{i}(\bar{x})\gle \gu\}$ and $S$ by copying and appending to $S_T$
with $\#{\mc O}_7(\{\tilde{p}_\mbbm{i}(\bar{x})\gle \gu\},S)\in O(|\{\tilde{p}_\mbbm{i}(\bar{x})\gle \gu\}|+|S|)\subseteq O(|\phi|^2)$;
$\sum_{i=1}^7 \#{\mc O}_i\in O(|\phi|^2)$;
by (\ref{eq00t}) for $n_0$, $\phi$, $\emptyset$, 
$\phi'$, $\tilde{f}_0(\bar{x})$, $\forall \bar{x}\, \phi'$, $\{\tilde{p}_\mbbm{i}(\bar{x})\gle \gu\}$, $S$, $\{\tilde{p}_\mbbm{i}(\bar{x})\gle \gu\}$ (a copy), $S$ (a copy), $q=8$, and $r=2$,
the time complexity of all elementary operations at the stages $1,\dots,7$ is 
in $O((\sum_{i=1}^7 \#{\mc O}_i)\cdot (\log (1+n_0)+\log ((\sum_{i=1}^7 \#{\mc O}_i)+|\phi|)))\subseteq O(|\phi|^2\cdot (\log (1+n_0)+\log |\phi|))$;
by (\ref{eq00s}) for $n_0$, $\phi$, $\emptyset$, 
$\phi'$, $\tilde{f}_0(\bar{x})$, $\forall \bar{x}\, \phi'$, $\{\tilde{p}_\mbbm{i}(\bar{x})\gle \gu\}$, $S$, $\{\tilde{p}_\mbbm{i}(\bar{x})\gle \gu\}$ (a copy), $S$ (a copy), $q=8$, and $r=2$,
the space complexity of all elementary operations at the stages $1,\dots,7$ is
in $O(((\sum_{i=1}^7 \#{\mc O}_i)+|\phi|^2)\cdot (\log (1+n_0)+\log |\phi|))\subseteq O(|\phi|^2\cdot (\log (1+n_0)+\log |\phi|))$;
the total number of all elementary operations of the translation of $\phi$ and $T$ to $S_T^\phi$ is in $O(|\phi|^2+|T|^2)$;
the total time complexity of the translation of $\phi$ and $T$ to $S_T^\phi$ is in $O(|\phi|^2\cdot (\log (1+n_0)+\log |\phi|)+|T|^2\cdot \log (1+n_0+|T|))$; 
(iii) holds.

(iv) can be proved straightforwardly.

So, in all Cases 1--3, (i,iii,iv) hold.

Let $T\models \phi$.
Then there does not exist an interpretation ${\mf A}$ of ${\mc L}$ satisfying ${\mf A}\models T$, ${\mf A}\not\models \phi$;
by (i), there does not exist an interpretation ${\mf A}'$ of ${\mc L}\cup \{\tilde{p}_\mbbm{j} \,|\, \mbbm{j}\in J_T^\phi\}$ satisfying ${\mf A}'\models S_T^\phi$; 
$S_T^\phi$ is unsatisfiable.
Let $S_T^\phi$ be unsatisfiable.
Then there does not exist an interpretation ${\mf A}'$ of ${\mc L}\cup \{\tilde{p}_\mbbm{j} \,|\, \mbbm{j}\in J_T^\phi\}$ satisfying ${\mf A}'\models S_T^\phi$;
by (i), there does not exist an interpretation ${\mf A}$ of ${\mc L}$ satisfying ${\mf A}\models T$, ${\mf A}\not\models \phi$;
$T\models \phi$; 
(ii) holds.
\qed
\end{proof}

\subsection{Full proofs of the points (iii) and (iv) and the statement (\ref{eq2d}) of Theorem \ref{T1}} 
\label{S7.4b}

\begin{proof}   
Case 1:
Let $T\subseteq_{\mc F} \mi{Form}_{\mc L}$. 
Then, by Corollary \ref{cor12}(c), $J_T^\phi=J_T\subseteq_{\mc F} \{(i,j) \,|\, i\geq n_0+1, j\in \mbb{N}\}\subset \{(i,j) \,|\, i\geq n_0, j\in \mbb{N}\}\subseteq \mbb{I}$,
$\mi{card}(J_T^\phi)=\mi{card}(J_T)\leq 2\cdot |T|\in O(|\phi|+|T|)$,
$S_T^\phi=S_T\subseteq_{\mc F} \mi{OrdCl}_{{\mc L}\cup \{\tilde{p}_\mbbm{j} \,|\, \mbbm{j}\in J_T^\phi=J_T\}}$, $|S_T^\phi|=|S_T|\in O(|T|^2)\subseteq O(|\phi|^2+|T|^2)$;
the translation of $\phi$ and $T$ to $S_T^\phi$ uses the input $\phi$, $T$, the output $S_T^\phi$, an auxiliary $\phi'$;
by Lemma \ref{le111}(b), $\phi'$ can be built up from $\phi$ via a postorder traversal of $\phi$ with $\#{\mc O}(\phi)\in O(|\phi|)$ and the time complexity in $O(|\phi|\cdot (\log (1+n_0)+\log |\phi|))$;
the test $\phi'\in \{\gz\}\cup \overline{C}_{\mc L}$ is with $\#{\mc O}(\phi')\in O(1)$ and the time complexity in $O(1)$;
by Corollary \ref{cor12}(c), the number of all elementary operations of the translation of $T$ to $S_T^\phi=S_T$ is in $O(|T|^2)$;
the time complexity of the translation of $T$ to $S_T^\phi=S_T$ is in $O(|T|^2\cdot \log (1+n_0+|T|))$;
the number of all elementary operations of the translation of $\phi$ and $T$ to $S_T^\phi$ is in $O(|\phi|^2+|T|^2)$;
the time complexity of the translation of $\phi$ and $T$ to $S_T^\phi$ is in $O(|\phi|^2\cdot (\log (1+n_0)+\log |\phi|)+|T|^2\cdot \log (1+n_0+|T|))$; 
(iii) holds.

$\mi{tcons}(S_T^\phi)-\{\gz,\gu\}=\mi{tcons}(S_T)-\{\gz,\gu\}\underset{\text{Corollary \ref{cor12}(e)}}{\subseteq} \mi{tcons}(T)-\{\gz,\gu\}\subseteq (\mi{tcons}(\phi)\cup \mi{tcons}(T))-\{\gz,\gu\}$; 
(iv) holds.

Case 2:
Let $T\subseteq_{\mc F} \mi{Form}_{\mc L}$. 
Then $J_T^\phi=\emptyset\subseteq_{\mc F} \{(i,j) \,|\, i\geq n_0\}\subseteq \mbb{I}$, $\mi{card}(J_T^\phi)=\mi{card}(\emptyset)=0\in O(|\phi|+|T|)$,
$S_T^\phi=\{\square\}\subseteq_{\mc F} \mi{OrdCl}_{\mc L}$, $|S_T^\phi|=|\{\square\}|=0\in O(|\phi|^2+|T|^2)$; 
the translation of $\phi$ and $T$ to $S_T^\phi$ uses the input $\phi$, $T$, the output $S_T^\phi$, an auxiliary $\phi'$;
by Lemma \ref{le111}(b), $\phi'$ can be built up from $\phi$ via a postorder traversal of $\phi$ with $\#{\mc O}(\phi)\in O(|\phi|)$ and the time complexity in $O(|\phi|\cdot (\log (1+n_0)+\log |\phi|))$;
the test $\phi'=\gu$ is with $\#{\mc O}(\phi')\in O(1)$ and the time complexity in $O(1)$;
$S_T^\phi$ can be built up from $\emptyset$ with $\#{\mc O}(\emptyset)\in O(1+|S_T^\phi|)=O(1)$ and the time complexity in $O(1)$;
the number of all elementary operations of the translation of $\phi$ and $T$ to $S_T^\phi$ is in $O(|\phi|^2+|T|^2)$;
the time complexity of the translation of $\phi$ and $T$ to $S_T^\phi$ is in $O(|\phi|^2\cdot (\log (1+n_0)+\log |\phi|)+|T|^2\cdot \log (1+n_0+|T|))$; 
(iii) holds.

$\mi{tcons}(S_T^\phi)-\{\gz,\gu\}=\mi{tcons}(\{\square\})-\{\gz,\gu\}=\emptyset\subseteq (\mi{tcons}(\phi)\cup \mi{tcons}(T))-\{\gz,\gu\}$; 
(iv) holds.

Case 3:
For all $C\in S$, 
$\mi{preds}(C)\cap \tilde{\mbb{P}}\underset{\text{Lemma \ref{le11}(d)}}{\neq} \emptyset$,
$\mi{preds}(C)\cap \tilde{\mbb{P}}\subseteq \mi{preds}(C)$, $\mi{preds}(C)\neq \mi{preds}(\square)=\emptyset$, $C\neq \square$;
$\square\not\in S$;
$\{\tilde{p}_\mbbm{i}(\bar{x})\gle \gu\}\cap S\overset{\text{Lemma \ref{le11}(d)}}{=\!\!=\!\!=\!\!=\!\!=\!\!=\!\!=\!\!=\!\!=\!\!=\!\!=\!\!=\!\!=} \emptyset$.
We distinguish three cases for $S_T$.

Case 3.1:
$S_T=\emptyset$.
Then $(\{\tilde{p}_\mbbm{i}(\bar{x})\gle \gu\}\cup S)\cap S_T=\emptyset$.

Case 3.2:
$S_T=\{\square\}$.
Then $\square\not\in \{\tilde{p}_\mbbm{i}(\bar{x})\gle \gu\}$, $\square\not\in S$, $(\{\tilde{p}_\mbbm{i}(\bar{x})\gle \gu\}\cup S)\cap S_T=\emptyset$.

Case 3.3:
$S_T\neq \emptyset, \{\square\}$.
Then, by Lemma \ref{le11}(d), for all $C\in S$, $\emptyset\neq \mi{preds}(C)\cap \tilde{\mbb{P}}\subseteq \{\tilde{p}_\mbbm{i}\}\cup \{\tilde{p}_\mbbm{j} \,|\, \mbbm{j}\in J\}$;
by Corollary \ref{cor12}(d), for all $C\in S_T$, $\emptyset\neq \mi{preds}(C)\cap \tilde{\mbb{P}}\subseteq \{\tilde{p}_\mbbm{j} \,|\, \mbbm{j}\in J_T\}$;
for all $C_1\in \{\tilde{p}_\mbbm{i}(\bar{x})\gle \gu\}\cup S$ and $C_2\in S_T$,
$C_1=\tilde{p}_\mbbm{i}(\bar{x})\gle \gu$, 
$\emptyset\neq \mi{preds}(C_1)\cap \tilde{\mbb{P}}=\mi{preds}(\tilde{p}_\mbbm{i}(\bar{x})\gle \gu)\cap \tilde{\mbb{P}}=\{\tilde{p}_\mbbm{i}\}\cap \tilde{\mbb{P}}=\{\tilde{p}_\mbbm{i}\}\subseteq 
                                                   \{\tilde{p}_\mbbm{i}\}\cup \{\tilde{p}_\mbbm{j} \,|\, \mbbm{j}\in J\}$,
or $C_1\in S$, $\emptyset\neq \mi{preds}(C_1)\cap \tilde{\mbb{P}}\subseteq \{\tilde{p}_\mbbm{i}\}\cup \{\tilde{p}_\mbbm{j} \,|\, \mbbm{j}\in J\}$;
$\emptyset\neq \mi{preds}(C_1)\cap \tilde{\mbb{P}}\subseteq \{\tilde{p}_\mbbm{i}\}\cup \{\tilde{p}_\mbbm{j} \,|\, \mbbm{j}\in J\}$,
$\emptyset\neq \mi{preds}(C_2)\cap \tilde{\mbb{P}}\subseteq \{\tilde{p}_\mbbm{j} \,|\, \mbbm{j}\in J_T\}$,
$(\mi{preds}(C_1)\cap \tilde{\mbb{P}})\cap (\mi{preds}(C_2)\cap \tilde{\mbb{P}})=
 (\{\tilde{p}_\mbbm{i}\}\cup \{\tilde{p}_\mbbm{j} \,|\, \mbbm{j}\in J\})\cap \{\tilde{p}_\mbbm{j} \,|\, \mbbm{j}\in J_T\}\overset{\text{(\ref{eq2c})}}{=\!\!=} \emptyset$;
for both $i$, $\mi{preds}(C_i)\cap \tilde{\mbb{P}}\neq \emptyset$; 
$\mi{preds}(C_1)\cap \tilde{\mbb{P}}\neq \mi{preds}(C_2)\cap \tilde{\mbb{P}}$, $\mi{preds}(C_1)\neq \mi{preds}(C_2)$, $C_1\neq C_2$;
$(\{\tilde{p}_\mbbm{i}(\bar{x})\gle \gu\}\cup S)\cap S_T=\emptyset$.

So, $\{\tilde{p}_\mbbm{i}(\bar{x})\gle \gu\}\cap S=\emptyset$;
in all Cases 3.1--3.3, $(\{\tilde{p}_\mbbm{i}(\bar{x})\gle \gu\}\cup S)\cap S_T=\emptyset$;
\begin{equation*}
\{\tilde{p}_\mbbm{i}(\bar{x})\gle \gu\}, S, S_T\ \text{are pairwise disjoint};
\end{equation*}
(\ref{eq2d}) holds.
\qed
\end{proof}

\subsection{Substitutions}
\label{S7.5}

Let $X=\{x_i \,|\, 1\leq i\leq n\}\subseteq \mi{Var}_{\mc L}$.
A substitution $\vartheta$ of ${\mc L}$ is a mapping $\vartheta : X\longrightarrow \mi{Term}_{\mc L}$.
$\vartheta$ is written in the form $x_1/\vartheta(x_1),\dots,x_n/\vartheta(x_n)$.
We denote $\mi{dom}(\vartheta)=X\subseteq_{\mc F} \mi{Var}_{\mc L}$ and $\mi{range}(\vartheta)=\bigcup_{x\in X} \mi{vars}(\vartheta(x))\subseteq_{\mc F} \mi{Var}_{\mc L}$.
The set of all substitutions of ${\mc L}$ is designated as $\mi{Subst}_{\mc L}$.
Let $t\in \mi{Term}_{\mc L}$ and $\vartheta, \vartheta'\in \mi{Subst}_{\mc L}$.
$\vartheta$ is a variable renaming iff $\vartheta : \mi{dom}(\vartheta)\longrightarrow \mi{Var}_{\mc L}$, and 
for all $x, x'\in \mi{dom}(\vartheta)$ satisfying $x\neq x'$, $\vartheta(x)\neq \vartheta(x')$.
We define $\mi{id}_{\mc L} : \mi{Var}_{\mc L}\longrightarrow \mi{Var}_{\mc L},\ \mi{id}_{\mc L}(x)=x$.
$\vartheta$ is applicable to $t$ iff $\mi{dom}(\vartheta)\supseteq \mi{vars}(t)$.
Let $\vartheta$ be applicable to $t$.
We define the application $t\vartheta$ of $\vartheta$ to $t$ by recursion on the structure of $t$ as follows:
\begin{alignat*}{1}
t\vartheta &= \left\{\begin{array}{ll}
                     \vartheta(t)                       &\ \text{\it if}\ t\in \mi{Var}_{\mc L}, \\[1mm]
                     f(t_1\vartheta,\dots,t_n\vartheta) &\ \text{\it if}\ t=f(t_1,\dots,t_n), f\in \mi{Func}_{\mc L}, t_i\in \mi{Term}_{\mc L};
                     \end{array}
              \right. \\[1mm]
           &\in \mi{Term}_{\mc L}.
\end{alignat*}
Note that $\mi{vars}(t\vartheta)=\mi{range}(\vartheta|_{\mi{vars}(t)})$.
Let $\mi{range}(\vartheta)\subseteq \mi{dom}(\vartheta')$.
We define the composition $\vartheta\circ \vartheta'\in \mi{Subst}_{\mc L}$ of $\vartheta$ and $\vartheta'$ 
as $\vartheta\circ \vartheta' : \mi{dom}(\vartheta)\longrightarrow \mi{Term}_{\mc L},\ \vartheta\circ \vartheta'(x)=\vartheta(x)\vartheta'$, 
$\mi{dom}(\vartheta\circ \vartheta')=\mi{dom}(\vartheta)$,
$\mi{range}(\vartheta\circ \vartheta')=\mi{range}(\vartheta'|_{\mi{range}(\vartheta)})$.
Note that composition of substitutions is associative.
Let $a\in \mi{Atom}_{\mc L}$.
$\vartheta$ is applicable to $a$ iff $\mi{dom}(\vartheta)\supseteq \mi{vars}(a)$.
Let $\vartheta$ be applicable to $a=p(t_1,\dots,t_n)$, $p\in \mi{Pred}_{\mc L}$, $t_i\in \mi{Term}_{\mc L}$.
We define the application $a\vartheta$ of $\vartheta$ to $a$ as $a\vartheta=p(t_1\vartheta,\dots,t_n\vartheta)\in \mi{Atom}_{\mc L}$.
Let $c\in \{\gz,\gu\}\cup \overline{C}_{\mc L}$.
$\vartheta$ is trivially applicable to $c$. 
We define the application $c\vartheta$ of $\vartheta$ to $c$ as $c\vartheta=c\in \{\gz,\gu\}\cup \overline{C}_{\mc L}$. 
Let $Q x\, a\in \mi{QAtom}_{\mc L}$, $Q\in \{\forall,\exists\}$, $x\in \mi{vars}(a)$, $a\in \mi{Atom}_{\mc L}$.
$\vartheta$ is applicable to $Q x\, a$ iff $\mi{dom}(\vartheta)\supseteq \mi{freevars}(Q x\, a)$ and $x\not\in \mi{range}(\vartheta|_{\mi{freevars}(Q x\, a)})$.
Let $\vartheta$ be applicable to $Q x\, a$.
We define the application $(Q x\, a)\vartheta$ of $\vartheta$ to $Q x\, a$ as $(Q x\, a)\vartheta=Q x\, a(\vartheta|_{\mi{freevars}(Q x\, a)}\cup x/x)\in \mi{QAtom}_{\mc L}$.
Note that $x\in \mi{vars}(a)$, $x\not\in \mi{freevars}(Q x\, a)=\mi{vars}(a)-\{x\}$, $\mi{boundvars}(Q x\, a)=\{x\}$, 
$\mi{dom}(\vartheta|_{\mi{freevars}(Q x\, a)}\cup x/x)=\mi{vars}(a)=\mi{freevars}(Q x\, a)\cup \{x\}=(\mi{vars}(a)-\{x\})\cup \{x\}$,
$x\in \mi{vars}(a(\vartheta|_{\mi{freevars}(Q x\, a)}\cup x/x))$,
$x\not\in \mi{freevars}((Q x\, a)\vartheta)=\mi{vars}(a(\vartheta|_{\mi{freevars}(Q x\, a)}\cup x/x))-\{x\}=\mi{range}(\vartheta|_{\mi{freevars}(Q x\, a)})$, $\mi{boundvars}((Q x\, a)\vartheta)=\{x\}$, 
$\mi{freevars}((Q x\, a)\vartheta)\cap \mi{boundvars}((Q x\, a)\vartheta)=(\mi{vars}(a(\vartheta|_{\mi{freevars}(Q x\, a)}\cup x/x))-\{x\})\cap \{x\}=\emptyset$.
Let $a^r\in \mi{Pow}_{\mc L}$, $a\in \mi{Atom}_{\mc L}\cup \overline{C}_{\mc L}\cup \mi{QAtom}_{\mc L}$, $r\in \mbb{Q}^+$. 
$\vartheta$ is applicable to $a^r$ iff $\vartheta$ is applicable to $a$.
Let $\vartheta$ be applicable to $a^r$.
We define the application $(a^r)\vartheta$ of $\vartheta$ to $a^r$ as $(a^r)\vartheta=(a\vartheta)^r\in \mi{Pow}_{\mc L}$.
Let $\Cn=a_0^{r_0}\swedge\cdots\swedge a_n^{r_n}\in \mi{Conj}_{\mc L}$, $a_i\in \mi{Atom}_{\mc L}\cup \overline{C}_{\mc L}\cup \mi{QAtom}_{\mc L}$, $r_i\in \mbb{Q}^+$.
$\vartheta$ is applicable to $\Cn$ iff, for all $i\leq n$, $\vartheta$ is applicable to $a_i^{r_i}\in \mi{Pow}_{\mc L}$.
Let $\vartheta$ be applicable to $\Cn$.
We define the application $\Cn\vartheta$ of $\vartheta$ to $\Cn$ as $\Cn\vartheta=(a_0^{r_0})\vartheta\mult\cdots\mult (a_n^{r_n})\vartheta\in \mi{Conj}_{\mc L}$. 
Note that for all $b_1^{q_1}, b_2^{q_2}\in \Cn\vartheta$, $b_i\in \mi{Atom}_{\mc L}\cup \overline{C}_{\mc L}\cup \mi{QAtom}_{\mc L}$, $q_i\in \mbb{Q}^+$, satisfying $b_1^{q_1}\neq b_2^{q_2}$, 
$b_1\neq b_2$.
Let $\varepsilon_1\diamond \varepsilon_2\in \mi{OrdLit}_{\mc L}$, $\varepsilon_i\in \{\gz,\gu\}\cup \mi{Conj}_{\mc L}$, $\diamond\in \{\geql,\gleq,\gle\}$.
$\vartheta$ is applicable to $\varepsilon_1\diamond \varepsilon_2$ iff, for both $i$, $\vartheta$ is applicable to $\varepsilon_i$.
Let $\vartheta$ be applicable to $\varepsilon_1\diamond \varepsilon_2$.
We define the application $(\varepsilon_1\diamond \varepsilon_2)\vartheta$ of $\vartheta$ to $\varepsilon_1\diamond \varepsilon_2$ 
as $(\varepsilon_1\diamond \varepsilon_2)\vartheta=(\varepsilon_1\vartheta)\diamond (\varepsilon_2\vartheta)\in \mi{OrdLit}_{\mc L}$. 
Let either $\mbb{E}=\mi{Term}_{\mc L}$ or $\mbb{E}=\mi{Atom}_{\mc L}$ or $\mbb{E}=\{\gz,\gu\}\cup \overline{C}_{\mc L}$ or $\mbb{E}=\mi{QAtom}_{\mc L}$ 
or $\mbb{E}=\mi{Pow}_{\mc L}$ or $\mbb{E}=\mi{Conj}_{\mc L}$ or $\mbb{E}=\mi{OrdLit}_{\mc L}$.
Let $\varepsilon\in \mbb{E}$ and $E\subseteq \mbb{E}$.
Note that if $\mi{dom}(\vartheta)\supseteq \mi{freevars}(\varepsilon)$ and $\mi{boundvars}(\varepsilon)\cap \mi{range}(\vartheta|_{\mi{freevars}(\varepsilon)})=\emptyset$,
then $\vartheta$ is applicable to $\varepsilon$;
if $\vartheta\subseteq \vartheta'$ and $\vartheta$ is applicable to $\varepsilon$, then $\vartheta'$ is applicable to $\varepsilon$.
$\vartheta$ is applicable to $E$ iff, for all $\varepsilon\in E$, $\vartheta$ is applicable to $\varepsilon$.
Let $\vartheta$ be applicable to $E$.
We define the application $E\vartheta$ of $\vartheta$ to $E$ as $E\vartheta=\{\varepsilon\vartheta \,|\, \varepsilon\in E\}\subseteq \mbb{E}$.
Note that if $\mi{dom}(\vartheta)\supseteq \mi{freevars}(E)$ and $\mi{boundvars}(E)\cap \mi{range}(\vartheta|_{\mi{freevars}(E)})=\emptyset$,
then $\vartheta$ is applicable to $E$;
if $\vartheta\subseteq \vartheta'$ and $\vartheta$ is applicable to $E$, then $\vartheta'$ is applicable to $E$.
Let $\varepsilon, \varepsilon'\in \mbb{E}$ or $\varepsilon, \varepsilon'\in \mi{OrdCl}_{\mc L}$. 
$\varepsilon'$ is an instance of $\varepsilon$ iff there exists $\vartheta^*\in \mi{Subst}_{\mc L}$ such that $\varepsilon'=\varepsilon\vartheta^*$.
$\varepsilon'$ is a variant of $\varepsilon$ iff there exists a variable renaming $\rho^*\in \mi{Subst}_{\mc L}$ such that $\varepsilon'=\varepsilon\rho^*$.
Let $C\in \mi{OrdCl}_{\mc L}$ and $S\subseteq \mi{OrdCl}_{\mc L}$.
$C$ is an instance (variant) of $S$ iff there exists $C^*\in S$ such that $C$ is an instance (variant) of $C^*$.
We denote $\mi{Inst}(S)=\{C \,|\, C\in \mi{OrdCl}_{\mc L}\ \text{\it is an instance of}\ S\}$ and $\mi{Vrnt}(S)=\{C \,|\, C\in \mi{OrdCl}_{\mc L}\ \text{\it is a variant of}\ S\}$.

\subsection{Full proof of Lemma \ref{le7}}
\label{S7.6}

\begin{proof}
Let $\mu=\mi{max}(m_0,\dots,m_n)$.
We proceed by induction on $\mu$.

Case 1 (the base case):
$\mu=0$.
Then, for all $i\leq n$, $m_i=\mu=\mi{max}(m_0,\dots,m_n)=0$;
$\{(\bigvee_{j=0}^{m_i} \varepsilon_j^i\diamond_j^i \upsilon_j^i)\vee C_i \,|\, \varepsilon_j^i, \upsilon_j^i\in \{\gz,\gu\}\cup \mi{GConj}_{{\mc L}\cup \tilde{\mbb{W}}}, 
                                                                                \diamond_j^i\in \{\geql,\gleq,\gle\}, i\leq n\}=
 \{\varepsilon_0^i\diamond_0^i \upsilon_0^i\vee C_i \,|\, \varepsilon_0^i, \upsilon_0^i\in \{\gz,\gu\}\cup \mi{GConj}_{{\mc L}\cup \tilde{\mbb{W}}},
                                                          \diamond_0^i\in \{\geql,\gleq,\gle\}, i\leq n\}\subseteq \mi{clo}^{\mc H}(S)$; 
there exist a deduction ${\mc D}=D_1,\dots,D_\lambda$, $D_j\in \mi{GOrdCl}_{{\mc L}\cup \tilde{\mbb{W}}}$, $\lambda\geq 1$, of $D_\lambda$ from $S$ by order hyperresolution,
a first-order language ${\mc L}_\lambda$, $S_\lambda\subseteq \mi{GOrdCl}_{{\mc L}_\lambda}$ satisfying
$\{\varepsilon_0^i\diamond_0^i \upsilon_0^i\vee C_i \,|\, \varepsilon_0^i, \upsilon_0^i\in \{\gz,\gu\}\cup \mi{GConj}_{{\mc L}_\lambda},
                                                          \diamond_0^i\in \{\geql,\gleq,\gle\}, i\leq n\}\subseteq S_\lambda\subseteq \mi{GOrdCl}_{{\mc L}_\lambda}$; 
for all ${\mc S}\in {\mc S}\mi{el}(\{\{j \,|\, j\leq m_i\}_i \,|\, i\leq n\})={\mc S}\mi{el}(\{\{0\}_i \,|\, i\leq n\})$, 
there exists a contradiction of $\{\varepsilon_{{\mc S}(i)}^i\diamond_{{\mc S}(i)}^i \upsilon_{{\mc S}(i)}^i \,|\, \varepsilon_{{\mc S}(i)}^i, \upsilon_{{\mc S}(i)}^i\in \{\gz,\gu\}\cup \mi{GConj}_{{\mc L}\cup \tilde{\mbb{W}}}, 
                                                                                                                   \diamond_{{\mc S}(i)}^i\in \{\geql,\gleq,\gle\}, i\leq n\}\subseteq \mi{GOrdCl}_{{\mc L}\cup \tilde{\mbb{W}}}$;
there exists a contradiction of $\{\varepsilon_0^i\diamond_0^i \upsilon_0^i \,|\, \varepsilon_0^i, \upsilon_0^i\in \{\gz,\gu\}\cup \mi{GConj}_{{\mc L}_\lambda},
                                                                                  \diamond_0^i\in \{\geql,\gleq,\gle\}, i\leq n\}\subseteq \mi{GOrdCl}_{{\mc L}_\lambda}$;
there exists $\emptyset\neq I^*\subseteq \{0,\dots,n\}$ satisfying that
$\{\varepsilon_0^i\diamond_0^i \upsilon_0^i \,|\, \varepsilon_0^i, \upsilon_0^i\in \{\gz,\gu\}\cup \mi{GConj}_{{\mc L}_\lambda},
                                                  \diamond_0^i\in \{\geql,\gleq,\gle\}, i\in I^*\}\subseteq 
 \{\varepsilon_0^i\diamond_0^i \upsilon_0^i \,|\, \varepsilon_0^i, \upsilon_0^i\in \{\gz,\gu\}\cup \mi{GConj}_{{\mc L}_\lambda},
                                                  \diamond_0^i\in \{\geql,\gleq,\gle\}, i\leq n\}\subseteq \mi{GOrdCl}_{{\mc L}_\lambda}$ is
minimal with respect to $\subseteq$ which there exists a contradiction of;
$\{\varepsilon_0^i\diamond_0^i \upsilon_0^i \,|\, \varepsilon_0^i, \upsilon_0^i\in \{\gz,\gu\}\cup \mi{GConj}_{{\mc L}_\lambda},
                                                  \diamond_0^i\in \{\geql,\gleq,\gle\}, i\in I^*\}\subseteq \mi{GOrdLit}_{{\mc L}_\lambda}$;
for all $i, i'\in I^*$ satisfying $i\neq i'$, 
$\varepsilon_0^i\diamond_0^i \upsilon_0^i\vee C_i\neq \varepsilon_0^{i'}\diamond_0^{i'} \upsilon_0^{i'}\vee C_{i'}$,
$\varepsilon_0^i\diamond_0^i \upsilon_0^i\neq \varepsilon_0^{i'}\diamond_0^{i'} \upsilon_0^{i'}$;
applying Rule (\cref{ceq4hr0}) 
to $\{\varepsilon_0^i\diamond_0^i \upsilon_0^i\vee C_i \,|\, \varepsilon_0^i, \upsilon_0^i\in \{\gz,\gu\}\cup \mi{GConj}_{{\mc L}_\lambda},
                                                             \diamond_0^i\in \{\geql,\gleq,\gle\}, i\in I^*\}\subseteq 
    \{\varepsilon_0^i\diamond_0^i \upsilon_0^i\vee C_i \,|\, \varepsilon_0^i, \upsilon_0^i\in \{\gz,\gu\}\cup \mi{GConj}_{{\mc L}_\lambda},
                                                             \diamond_0^i\in \{\geql,\gleq,\gle\}, i\leq n\}\subseteq
    S_\lambda$ with respect to $\lambda$, ${\mc L}_\lambda$, and $S_\lambda$,
we derive $\bigvee_{i\in I^*} C_i\in S_{\lambda+1}\subseteq \mi{clo}^{\mc H}(S)$;
the statement holds.

Case 2 (the induction case):
$\mu\geq 1$.
Then, for all $i\leq n$, $m_i\leq \mu=\mi{max}(m_0,\dots,m_n)\geq 1$.
We put $A=\{i \,|\, i\leq n, m_i=\mu\}$ and $B=\{i \,|\, i\leq n, m_i\leq \mu-1\}$, $A\cup B=\{0,\dots,n\}$, $A\cap B=\emptyset$.
Hence, $\{(\bigvee_{j=0}^{m_i} \varepsilon_j^i\diamond_j^i \upsilon_j^i)\vee C_i \,|\, \varepsilon_j^i, \upsilon_j^i\in \{\gz,\gu\}\cup \mi{GConj}_{{\mc L}\cup \tilde{\mbb{W}}},
                                                                                       \diamond_j^i\in \{\geql,\gleq,\gle\}, i\leq n\}=
        \{(\bigvee_{j=0}^{\mu-1} \varepsilon_j^i\diamond_j^i \upsilon_j^i)\vee \varepsilon_\mu^i\diamond_\mu^i \upsilon_\mu^i\vee C_i \,|\, \varepsilon_j^i, \upsilon_j^i\in \{\gz,\gu\}\cup \mi{GConj}_{{\mc L}\cup \tilde{\mbb{W}}},
                                                                                                                                            \diamond_j^i\in \{\geql,\gleq,\gle\}, i\in A\}\cup 
        \{(\bigvee_{j=0}^{m_i} \varepsilon_j^i\diamond_j^i \upsilon_j^i)\vee C_i \,|\, \varepsilon_j^i, \upsilon_j^i\in \{\gz,\gu\}\cup \mi{GConj}_{{\mc L}\cup \tilde{\mbb{W}}},
                                                                                       \diamond_j^i\in \{\geql,\gleq,\gle\}, i\in B\}\subseteq \mi{clo}^{\mc H}(S)$;
for all ${\mc S}\in {\mc S}\mi{el}(\{\{j \,|\, j\leq m_i\}_i \,|\, i\leq n\})\supseteq {\mc S}\mi{el}(\{\{j \,|\, j\leq \mu-1\}_i \,|\, i\in A\}\cup \{\{j \,|\, j\leq m_i\}_i \,|\, i\in B\})$,
there exists a contradiction of $\{\varepsilon_{{\mc S}(i)}^i\diamond_{{\mc S}(i)}^i \upsilon_{{\mc S}(i)}^i \,|\, \varepsilon_{{\mc S}(i)}^i, \upsilon_{{\mc S}(i)}^i\in \{\gz,\gu\}\cup \mi{GConj}_{{\mc L}\cup \tilde{\mbb{W}}},
                                                                                                                   \diamond_{{\mc S}(i)}^i\in \{\geql,\gleq,\gle\}, i\leq n\}\subseteq \mi{GOrdCl}_{{\mc L}\cup \tilde{\mbb{W}}}$;
for all $i\in B$, $m_i\leq \mu-1$;
$\mi{max}(\{\mu-1\}\cup \{m_i \,|\, i\in B\})=\mu-1$;
by induction hypothesis for $\mu-1$, there exist $I_A^*\subseteq A$ and $I_B^*\subseteq B$, $\emptyset\neq I_A^*\cup I_B^*\subseteq A\cup B=\{0,\dots,n\}$, $I_A^*\cap I_B^*=A\cap B=\emptyset$, satisfying
$(\bigvee_{i\in I_A^*} \varepsilon_\mu^i\diamond_\mu^i \upsilon_\mu^i\vee C_i)\vee \bigvee_{i\in I_B^*} C_i\in \mi{clo}^{\mc H}(S)$.
We next prove the following statement:
\begin{alignat}{1}
\label{eq6a}
& \begin{minipage}[t]{\linewidth-15mm}
  Let $D\subseteq A$. 
  There exist $J_D^*\subseteq A-D$ and $K_D^*\subseteq D\cup B$, $\emptyset\neq J_D^*\cup K_D^*\subseteq \{0,\dots,n\}$, $J_D^*\cap K_D^*=\emptyset$, such that
  $(\bigvee_{i\in J_D^*} \varepsilon_\mu^i\diamond_\mu^i \upsilon_\mu^i\vee C_i)\vee \bigvee_{i\in K_D^*} C_i\in \mi{clo}^{\mc H}(S)$.
  \end{minipage}
\end{alignat}
Then $A\cup B=\{0,\dots,n\}$.
We proceed by induction on $\mi{card}(D)\leq \mi{card}(A)\leq \mi{card}(\{0,\dots,n\})=n+1$.

Case 2.1 (the base case):
$\mi{card}(D)=0$.
Then $D=\emptyset$.
We put $J_\emptyset^*=I_A^*\subseteq A$ and $K_\emptyset^*=I_B^*\subseteq B$.
Hence, $\emptyset\neq J_\emptyset^*\cup K_\emptyset^*=I_A^*\cup I_B^*\subseteq \{0,\dots,n\}$, $J_\emptyset^*\cap K_\emptyset^*=I_A^*\cap I_B^*=\emptyset$,
$(\bigvee_{i\in J_\emptyset^*} \varepsilon_\mu^i\diamond_\mu^i \upsilon_\mu^i\vee C_i)\vee \bigvee_{i\in K_\emptyset^*} C_i=
 (\bigvee_{i\in I_A^*} \varepsilon_\mu^i\diamond_\mu^i \upsilon_\mu^i\vee C_i)\vee \bigvee_{i\in I_B^*} C_i\in \mi{clo}^{\mc H}(S)$;
(\ref{eq6a}) holds.

Case 2.2 (the induction case):
$\mi{card}(D)\geq 1$.
Then $D\neq \emptyset$;
for all $d\in D\subseteq A$, by induction hypothesis for $D-\{d\}\subset D\subseteq A$, $\mi{card}(D-\{d\})=\mi{card}(D)-1$,
there exist $J_{D-\{d\}}^*\subseteq A-(D-\{d\})=(A-D)\cup \{d\}$ and $K_{D-\{d\}}^*\subseteq (D-\{d\})\cup B$,
$\emptyset\neq J_{D-\{d\}}^*\cup K_{D-\{d\}}^*\subseteq \{0,\dots,n\}$, $J_{D-\{d\}}^*\cap K_{D-\{d\}}^*=\emptyset$, satisfying
$(\bigvee_{i\in J_{D-\{d\}}^*} \varepsilon_\mu^i\diamond_\mu^i \upsilon_\mu^i\vee C_i)\vee \bigvee_{i\in K_{D-\{d\}}^*} C_i\in \mi{clo}^{\mc H}(S)$.
We distinguish two cases.

Case 2.2.1:
There exists $d^*\in D$ such that $J_{D-\{d^*\}}^*\subseteq A-D$.
We put $J_D^*=J_{D-\{d^*\}}^*\subseteq A-D$ and $K_D^*=K_{D-\{d^*\}}^*\subseteq (D-\{d^*\})\cup B\subseteq D\cup B$.
Hence, $\emptyset\neq J_D^*\cup K_D^*=J_{D-\{d^*\}}^*\cup K_{D-\{d^*\}}^*\subseteq \{0,\dots,n\}$, $J_D^*\cap K_D^*=J_{D-\{d^*\}}^*\cap K_{D-\{d^*\}}^*=\emptyset$,
$(\bigvee_{i\in J_D^*} \varepsilon_\mu^i\diamond_\mu^i \upsilon_\mu^i\vee C_i)\vee \bigvee_{i\in K_D^*} C_i=
 (\bigvee_{i\in J_{D-\{d^*\}}^*} \varepsilon_\mu^i\diamond_\mu^i \upsilon_\mu^i\vee C_i)\vee \bigvee_{i\in K_{D-\{d^*\}}^*} C_i\in \mi{clo}^{\mc H}(S)$;
(\ref{eq6a}) holds.

Case 2.2.2:
For all $d\in D$, $d\in J_{D-\{d\}}^*$.
Then $\{(\bigvee_{j=0}^{\mu-1} \varepsilon_j^i\diamond_j^i \upsilon_j^i)\vee \varepsilon_\mu^i\diamond_\mu^i \upsilon_\mu^i\vee C_i \,|\, \varepsilon_j^i, \upsilon_j^i\in \{\gz,\gu\}\cup \mi{GConj}_{{\mc L}\cup \tilde{\mbb{W}}},
                                                                                                                                          \diamond_j^i\in \{\geql,\gleq,\gle\}, i\in A\}\cup 
      \{(\bigvee_{j=0}^{m_i} \varepsilon_j^i\diamond_j^i \upsilon_j^i)\vee C_i \,|\, \varepsilon_j^i, \upsilon_j^i\in \{\gz,\gu\}\cup \mi{GConj}_{{\mc L}\cup \tilde{\mbb{W}}},
                                                                                     \diamond_j^i\in \{\geql,\gleq,\gle\}, i\in B\}\subseteq \mi{clo}^{\mc H}(S)$;
for all $i\in A-D\subseteq A$,
$(\bigvee_{j=0}^{\mu-1} \varepsilon_j^i\diamond_j^i \upsilon_j^i)\vee \varepsilon_\mu^i\diamond_\mu^i \upsilon_\mu^i\vee C_i\in \mi{clo}^{\mc H}(S)$; 
for all $d\in D$,
$\varepsilon_\mu^d\diamond_\mu^d \upsilon_\mu^d\vee C_d\vee (\bigvee_{i\in J_{D-\{d\}}^*-\{d\}} \varepsilon_\mu^i\diamond_\mu^i \upsilon_\mu^i\vee C_i)\vee \bigvee_{i\in K_{D-\{d\}}^*} C_i=
 (\bigvee_{i\in J_{D-\{d\}}^*} \varepsilon_\mu^i\diamond_\mu^i \upsilon_\mu^i\vee C_i)\vee \bigvee_{i\in K_{D-\{d\}}^*} C_i\in \mi{clo}^{\mc H}(S)$;
for all $i\in B$, $(\bigvee_{j=0}^{m_i} \varepsilon_j^i\diamond_j^i \upsilon_j^i)\vee C_i\in \mi{clo}^{\mc H}(S)$;
$D\subseteq A$, $(A-D)\cup D\cup B=A\cup B=\{0,\dots,n\}$;
for all ${\mc S}\in {\mc S}\mi{el}(\{\{j \,|\, j\leq m_i\}_i \,|\, i\leq n\})\supseteq 
                    {\mc S}\mi{el}(\{\{j \,|\, j\leq \mu-1\}_i \,|\, i\in A-D\}\cup \{\{\mu\}_d \,|\, d\in D\}\cup \{\{j \,|\, j\leq m_i\}_i \,|\, i\in B\})$,
there exists a contradiction of $\{\varepsilon_{{\mc S}(i)}^i\diamond_{{\mc S}(i)}^i \upsilon_{{\mc S}(i)}^i \,|\, \varepsilon_{{\mc S}(i)}^i, \upsilon_{{\mc S}(i)}^i\in \{\gz,\gu\}\cup \mi{GConj}_{{\mc L}\cup \tilde{\mbb{W}}},
                                                                                                                   \diamond_{{\mc S}(i)}^i\in \{\geql,\gleq,\gle\}, i\leq n\}\subseteq \mi{GOrdCl}_{{\mc L}\cup \tilde{\mbb{W}}}$;
for all $i\in B$, $m_i\leq \mu-1$;
$\mi{max}(\{\mu-1\}\cup \{0\}\cup \{m_i \,|\, i\in B\})=\mu-1$;
by induction hypothesis for $\mu-1$, there exist $M_{A-D}^*\subseteq A-D$, $M_D^*\subseteq D$, $M_B^*\subseteq B$,
$\emptyset\neq M_{A-D}^*\cup M_D^*\cup M_B^*\subseteq (A-D)\cup D\cup B=\{0,\dots,n\}$,
$M_{A-D}^*\cap M_D^*=(A-D)\cap D=\emptyset$,
$M_{A-D}^*\cap M_B^*=(A-D)\cap B=A\cap B=\emptyset$,
$M_D^*\cap M_B^*=D\cap B=A\cap B=\emptyset$, satisfying
$(\bigvee_{i\in M_{A-D}^*} \varepsilon_\mu^i\diamond_\mu^i \upsilon_\mu^i\vee C_i)\vee 
 (\bigvee_{d\in M_D^*} (\bigvee_{i\in J_{D-\{d\}}^*-\{d\}} \varepsilon_\mu^i\diamond_\mu^i \upsilon_\mu^i\vee C_i)\vee C_d\vee \bigvee_{i\in K_{D-\{d\}}^*} C_i)\vee
 \bigvee_{i\in M_B^*} C_i\in \mi{clo}^{\mc H}(S)$;
for all $d\in M_D^*\subseteq D$, $J_{D-\{d\}}^*\subseteq (A-D)\cup \{d\}$, $((A-D)\cup \{d\})-\{d\}=((A-D)-\{d\})\cup (\{d\}-\{d\})=A-D$, $K_{D-\{d\}}^*\subseteq (D-\{d\})\cup B$.
We put $J_D^*=M_{A-D}^*\cup \bigcup_{d\in M_D^*} J_{D-\{d\}}^*-\{d\}\subseteq (A-D)\cup \bigcup_{d\in M_D^*} ((A-D)\cup \{d\})-\{d\}=A-D$ and
$K_D^*=M_D^*\cup (\bigcup_{d\in M_D^*} K_{D-\{d\}}^*)\cup M_B^*\subseteq D\cup (\bigcup_{d\in M_D^*} (D-\{d\})\cup B)\cup B=D\cup B$.
Hence, $\emptyset\neq M_{A-D}^*\cup M_D^*\cup M_B^*\subseteq J_D^*\cup K_D^*\subseteq (A-D)\cup D\cup B=\{0,\dots,n\}$,
$J_D^*\cap K_D^*=(A-D)\cap (D\cup B)=((A-D)\cap D)\cup ((A-D)\cap B)=\emptyset$,
$(\bigvee_{i\in J_D^*} \varepsilon_\mu^i\diamond_\mu^i \upsilon_\mu^i\vee C_i)\vee \bigvee_{i\in K_D^*} C_i=
 (\bigvee_{i\in M_{A-D}^*} \varepsilon_\mu^i\diamond_\mu^i \upsilon_\mu^i\vee C_i)\vee 
 (\bigvee_{d\in M_D^*} \bigvee_{i\in J_{D-\{d\}}^*-\{d\}} \varepsilon_\mu^i\diamond_\mu^i \upsilon_\mu^i\vee C_i)\vee
 (\bigvee_{d\in M_D^*} C_d)\vee (\bigvee_{d\in M_D^*} \bigvee_{i\in K_{D-\{d\}}^*} C_i)\vee \bigvee_{i\in M_B^*} C_i=
 (\bigvee_{i\in M_{A-D}^*} \varepsilon_\mu^i\diamond_\mu^i \upsilon_\mu^i\vee C_i)\vee
 (\bigvee_{d\in M_D^*} (\bigvee_{i\in J_{D-\{d\}}^*-\{d\}} \varepsilon_\mu^i\diamond_\mu^i \upsilon_\mu^i\vee C_i)\vee C_d\vee \bigvee_{i\in K_{D-\{d\}}^*} C_i)\vee
 \bigvee_{i\in M_B^*} C_i\in \mi{clo}^{\mc H}(S)$;
(\ref{eq6a}) holds.

So, in all Cases 2.1, 2.2.1, 2.2.2, (\ref{eq6a}) holds.
The induction is completed.
Thus, (\ref{eq6a}) holds.

Hence, by (\ref{eq6a}) for $A$, there exist $J_A^*=A-A=\emptyset$ and $\emptyset\neq K_A^*\subseteq A\cup B=\{0,\dots,n\}$ satisfying $\bigvee_{i\in K_A^*} C_i\in \mi{clo}^{\mc H}(S)$.
We put $I^*=K_A^*$, $\emptyset\neq I^*=K_A^*\subseteq \{0,\dots,n\}$. 
Then $\bigvee_{i\in I^*} C_i=\bigvee_{i\in K_A^*} C_i\in \mi{clo}^{\mc H}(S)$; 
the statement holds.

So, in both Cases 1 and 2, the statement holds.
The induction is completed.
\qed
\end{proof}

\subsection{Full proof of Lemma \ref{le8}}
\label{S7.7}

\begin{proof}
We proceed by contradiction.
Let, for all ${\mc S}\in {\mc S}\mi{el}(\{\{j \,|\, j\leq m_\iota\}_\iota \,|\, \iota<\gamma\})$, there exist a contradiction 
of $\{\varepsilon_{{\mc S}(\iota)}^\iota\diamond_{{\mc S}(\iota)}^\iota \upsilon_{{\mc S}(\iota)}^\iota \,|\, \varepsilon_{{\mc S}(\iota)}^\iota, \upsilon_{{\mc S}(\iota)}^\iota\in \{\gz,\gu\}\cup \mi{GConj}_{{\mc L}\cup \tilde{\mbb{W}}},
                                                                                                              \diamond_{{\mc S}(\iota)}^\iota\in \{\geql,\gleq,\gle\}, \iota<\gamma\}\subseteq \mi{GOrdCl}_{{\mc L}\cup \tilde{\mbb{W}}}$.
We put ${\mc S}^* : \gamma\longrightarrow \bigcup \{\{j \,|\, j\leq m_\iota\}_\iota \,|\, \iota<\gamma\},\ {\mc S}(\iota)=0\in \{j \,|\, j\leq m_\iota\}_\iota$.
Then ${\mc S}^*\in {\mc S}\mi{el}(\{\{j \,|\, j\leq m_\iota\}_\iota \,|\, \iota<\gamma\})\neq \emptyset$;
for all ${\mc S}\in {\mc S}\mi{el}(\{\{j \,|\, j\leq m_\iota\}_\iota \,|\, \iota<\gamma\})$,
there exists $l^*\in \{\varepsilon_{{\mc S}(\iota)}^\iota\diamond_{{\mc S}(\iota)}^\iota \upsilon_{{\mc S}(\iota)}^\iota \,|\, \varepsilon_{{\mc S}(\iota)}^\iota, \upsilon_{{\mc S}(\iota)}^\iota\in \{\gz,\gu\}\cup \mi{GConj}_{{\mc L}\cup \tilde{\mbb{W}}},
                                                                                                                               \diamond_{{\mc S}(\iota)}^\iota\in \{\geql,\gleq,\gle\}, \iota<\gamma\}\subseteq \mi{GOrdCl}_{{\mc L}\cup \tilde{\mbb{W}}}$ satisfying that 
$l^*\in \mi{GOrdLit}_{{\mc L}\cup \tilde{\mbb{W}}}$ is a contradiction,
or there exist $\{l_0,\dots,l_n\}\subseteq \{\varepsilon_{{\mc S}(\iota)}^\iota\diamond_{{\mc S}(\iota)}^\iota \upsilon_{{\mc S}(\iota)}^\iota \,|\, \varepsilon_{{\mc S}(\iota)}^\iota, \upsilon_{{\mc S}(\iota)}^\iota\in \{\gz,\gu\}\cup \mi{GConj}_{{\mc L}\cup \tilde{\mbb{W}}},
                                                                                                                                                     \diamond_{{\mc S}(\iota)}^\iota\in \{\geql,\gleq,\gle\}, \iota<\gamma\}\subseteq \mi{GOrdCl}_{{\mc L}\cup \tilde{\mbb{W}}}$
being guarded with respect to $\{\varepsilon_{{\mc S}(\iota)}^\iota\diamond_{{\mc S}(\iota)}^\iota \upsilon_{{\mc S}(\iota)}^\iota \,|\, \varepsilon_{{\mc S}(\iota)}^\iota, \upsilon_{{\mc S}(\iota)}^\iota\in \{\gz,\gu\}\cup \mi{GConj}_{{\mc L}\cup \tilde{\mbb{W}}},
                                                                                                                                         \diamond_{{\mc S}(\iota)}^\iota\in \{\geql,\gleq,\gle\}, \iota<\gamma\}$,
$\{l_0,\dots,l_n\}\subseteq \mi{GOrdLit}_{\mi{GAtom}_{{\mc L}\cup \tilde{\mbb{W}}}\cup \{\gu\}\cup \overline{C}_{\mc L}\cup \mi{GQAtom}_{{\mc L}\cup \tilde{\mbb{W}}}}^{{\mc L}\cup \tilde{\mbb{W}}}$,
$\langle l_0\rangle,\dots,\langle l_n\rangle\in \mi{GLit}_{\mi{GAtom}_{{\mc L}\cup \tilde{\mbb{W}}}\cup \{\gu\}\cup \overline{C}_{\mc L}\cup \mi{GQAtom}_{{\mc L}\cup \tilde{\mbb{W}}}}^{{\mc L}\cup \tilde{\mbb{W}}}$, 
$r_0,\dots,r_n\in \mbb{Q}^+$ satisfying that 
$\bigmult_{i=0}^n \langle l_i\rangle^{r_i}\in \mi{GLit}_{\mi{GAtom}_{{\mc L}\cup \tilde{\mbb{W}}}\cup \{\gu\}\cup \overline{C}_{\mc L}\cup \mi{GQAtom}_{{\mc L}\cup \tilde{\mbb{W}}}}^{{\mc L}\cup \tilde{\mbb{W}}}$ is a contradiction,
or there exists $\varepsilon_1^*\diamond^* \varepsilon_2^*\in \{\varepsilon_{{\mc S}(\iota)}^\iota\diamond_{{\mc S}(\iota)}^\iota \upsilon_{{\mc S}(\iota)}^\iota \,|\, \varepsilon_{{\mc S}(\iota)}^\iota, \upsilon_{{\mc S}(\iota)}^\iota\in \{\gz,\gu\}\cup \mi{GConj}_{{\mc L}\cup \tilde{\mbb{W}}},
                                                                                                                                                                        \diamond_{{\mc S}(\iota)}^\iota\in \{\geql,\gleq,\gle\}, \iota<\gamma\}\subseteq \mi{GOrdCl}_{{\mc L}\cup \tilde{\mbb{W}}}$, 
$\varepsilon_1^*\in \{\gu\}\cup \mi{GConj}_{{\mc L}\cup \tilde{\mbb{W}}}$, $\diamond^*\in \{\geql,\gleq\}$, $\varepsilon_2^*\in \{\gz\}\cup \mi{GConj}_{{\mc L}\cup \tilde{\mbb{W}}}$, satisfying
$\{\gz\gle a \,|\, a\in \mi{atoms}(\varepsilon_1^*)\cup \mi{qatoms}(\varepsilon_1^*)\}\subseteq \{\varepsilon_{{\mc S}(\iota)}^\iota\diamond_{{\mc S}(\iota)}^\iota \upsilon_{{\mc S}(\iota)}^\iota \,|\, \varepsilon_{{\mc S}(\iota)}^\iota, \upsilon_{{\mc S}(\iota)}^\iota\in \{\gz,\gu\}\cup \mi{GConj}_{{\mc L}\cup \tilde{\mbb{W}}},
                                                                                                                                                                                                          \diamond_{{\mc S}(\iota)}^\iota\in \{\geql,\gleq,\gle\}, \iota<\gamma\}$, and
if $\varepsilon_2^*\in \mi{GConj}_{{\mc L}\cup \tilde{\mbb{W}}}$, there exists $a^*\in \mi{atoms}(\varepsilon_2^*)\cup \mi{qatoms}(\varepsilon_2^*)$ satisfying 
$a^*\geql \gz\in \{\varepsilon_{{\mc S}(\iota)}^\iota\diamond_{{\mc S}(\iota)}^\iota \upsilon_{{\mc S}(\iota)}^\iota \,|\, \varepsilon_{{\mc S}(\iota)}^\iota, \upsilon_{{\mc S}(\iota)}^\iota\in \{\gz,\gu\}\cup \mi{GConj}_{{\mc L}\cup \tilde{\mbb{W}}},
                                                                                                                           \diamond_{{\mc S}(\iota)}^\iota\in \{\geql,\gleq,\gle\}, \iota<\gamma\}$,
or there exist $\varepsilon^*\gle \Cn^*\in \{\varepsilon_{{\mc S}(\iota)}^\iota\diamond_{{\mc S}(\iota)}^\iota \upsilon_{{\mc S}(\iota)}^\iota \,|\, \varepsilon_{{\mc S}(\iota)}^\iota, \upsilon_{{\mc S}(\iota)}^\iota\in \{\gz,\gu\}\cup \mi{GConj}_{{\mc L}\cup \tilde{\mbb{W}}},
                                                                                                                                                     \diamond_{{\mc S}(\iota)}^\iota\in \{\geql,\gleq,\gle\}, \iota<\gamma\}\subseteq \mi{GOrdCl}_{{\mc L}\cup \tilde{\mbb{W}}}$, 
$\varepsilon^*\in \{\gz\}\cup \mi{GConj}_{{\mc L}\cup \tilde{\mbb{W}}}$, $\Cn^*\in \mi{GConj}_{{\mc L}\cup \tilde{\mbb{W}}}$, and $a^*\in \mi{atoms}(\Cn^*)\cup \mi{qatoms}(\Cn^*)$ satisfying 
$a^*\geql \gz\in \{\varepsilon_{{\mc S}(\iota)}^\iota\diamond_{{\mc S}(\iota)}^\iota \upsilon_{{\mc S}(\iota)}^\iota \,|\, \varepsilon_{{\mc S}(\iota)}^\iota, \upsilon_{{\mc S}(\iota)}^\iota\in \{\gz,\gu\}\cup \mi{GConj}_{{\mc L}\cup \tilde{\mbb{W}}},
                                                                                                                           \diamond_{{\mc S}(\iota)}^\iota\in \{\geql,\gleq,\gle\}, \iota<\gamma\}$;
there exists the least $\lambda_{\mc S}^*<\gamma\leq \omega$ with respect to $\leq$ satisfying that
there exists $l^*\in \{\varepsilon_{{\mc S}(\iota)}^\iota\diamond_{{\mc S}(\iota)}^\iota \upsilon_{{\mc S}(\iota)}^\iota \,|\, \varepsilon_{{\mc S}(\iota)}^\iota, \upsilon_{{\mc S}(\iota)}^\iota\in \{\gz,\gu\}\cup \mi{GConj}_{{\mc L}\cup \tilde{\mbb{W}}},
                                                                                                                               \diamond_{{\mc S}(\iota)}^\iota\in \{\geql,\gleq,\gle\}, \iota\leq \lambda_{\mc S}^*<\gamma\leq \omega\}\subseteq \mi{GOrdCl}_{{\mc L}\cup \tilde{\mbb{W}}}$ satisfying that 
$l^*\in \mi{GOrdLit}_{{\mc L}\cup \tilde{\mbb{W}}}$ is a contradiction,
or there exist $\{l_0,\dots,l_n\}\subseteq \{\varepsilon_{{\mc S}(\iota)}^\iota\diamond_{{\mc S}(\iota)}^\iota \upsilon_{{\mc S}(\iota)}^\iota \,|\, \varepsilon_{{\mc S}(\iota)}^\iota, \upsilon_{{\mc S}(\iota)}^\iota\in \{\gz,\gu\}\cup \mi{GConj}_{{\mc L}\cup \tilde{\mbb{W}}},
                                                                                                                                                     \diamond_{{\mc S}(\iota)}^\iota\in \{\geql,\gleq,\gle\}, \iota\leq \lambda_{\mc S}^*<\gamma\leq \omega\}\subseteq \mi{GOrdCl}_{{\mc L}\cup \tilde{\mbb{W}}}$
being guarded with respect to $\{\varepsilon_{{\mc S}(\iota)}^\iota\diamond_{{\mc S}(\iota)}^\iota \upsilon_{{\mc S}(\iota)}^\iota \,|\, \varepsilon_{{\mc S}(\iota)}^\iota, \upsilon_{{\mc S}(\iota)}^\iota\in \{\gz,\gu\}\cup \mi{GConj}_{{\mc L}\cup \tilde{\mbb{W}}},
                                                                                                                                         \diamond_{{\mc S}(\iota)}^\iota\in \{\geql,\gleq,\gle\}, \iota\leq \lambda_{\mc S}^*<\gamma\leq \omega\}$,
$\{l_0,\dots,l_n\}\subseteq \mi{GOrdLit}_{\mi{GAtom}_{{\mc L}\cup \tilde{\mbb{W}}}\cup \{\gu\}\cup \overline{C}_{\mc L}\cup \mi{GQAtom}_{{\mc L}\cup \tilde{\mbb{W}}}}^{{\mc L}\cup \tilde{\mbb{W}}}$,
$\langle l_0\rangle,\dots,\langle l_n\rangle\in \mi{GLit}_{\mi{GAtom}_{{\mc L}\cup \tilde{\mbb{W}}}\cup \{\gu\}\cup \overline{C}_{\mc L}\cup \mi{GQAtom}_{{\mc L}\cup \tilde{\mbb{W}}}}^{{\mc L}\cup \tilde{\mbb{W}}}$, 
$r_0,\dots,r_n\in \mbb{Q}^+$ satisfying that 
$\bigmult_{i=0}^n \langle l_i\rangle^{r_i}\in \mi{GLit}_{\mi{GAtom}_{{\mc L}\cup \tilde{\mbb{W}}}\cup \{\gu\}\cup \overline{C}_{\mc L}\cup \mi{GQAtom}_{{\mc L}\cup \tilde{\mbb{W}}}}^{{\mc L}\cup \tilde{\mbb{W}}}$ is a contradiction,
or there exists $\varepsilon_1^*\diamond^* \varepsilon_2^*\in \{\varepsilon_{{\mc S}(\iota)}^\iota\diamond_{{\mc S}(\iota)}^\iota \upsilon_{{\mc S}(\iota)}^\iota \,|\, \varepsilon_{{\mc S}(\iota)}^\iota, \upsilon_{{\mc S}(\iota)}^\iota\in \{\gz,\gu\}\cup \mi{GConj}_{{\mc L}\cup \tilde{\mbb{W}}},
                                                                                                                                                                        \diamond_{{\mc S}(\iota)}^\iota\in \{\geql,\gleq,\gle\}, \iota\leq \lambda_{\mc S}^*<\gamma\leq \omega\}\subseteq \mi{GOrdCl}_{{\mc L}\cup \tilde{\mbb{W}}}$, 
$\varepsilon_1^*\in \{\gu\}\cup \mi{GConj}_{{\mc L}\cup \tilde{\mbb{W}}}$, $\diamond^*\in \{\geql,\gleq\}$, $\varepsilon_2^*\in \{\gz\}\cup \mi{GConj}_{{\mc L}\cup \tilde{\mbb{W}}}$, satisfying
$\{\gz\gle a \,|\, a\in \mi{atoms}(\varepsilon_1^*)\cup \mi{qatoms}(\varepsilon_1^*)\}\subseteq \{\varepsilon_{{\mc S}(\iota)}^\iota\diamond_{{\mc S}(\iota)}^\iota \upsilon_{{\mc S}(\iota)}^\iota \,|\, \varepsilon_{{\mc S}(\iota)}^\iota, \upsilon_{{\mc S}(\iota)}^\iota\in \{\gz,\gu\}\cup \mi{GConj}_{{\mc L}\cup \tilde{\mbb{W}}},
                                                                                                                                                                                                          \diamond_{{\mc S}(\iota)}^\iota\in \{\geql,\gleq,\gle\}, \iota\leq \lambda_{\mc S}^*<\gamma\leq \omega\}$, and
if $\varepsilon_2^*\in \mi{GConj}_{{\mc L}\cup \tilde{\mbb{W}}}$, there exists $a^*\in \mi{atoms}(\varepsilon_2^*)\cup \mi{qatoms}(\varepsilon_2^*)$ satisfying 
$a^*\geql \gz\in \{\varepsilon_{{\mc S}(\iota)}^\iota\diamond_{{\mc S}(\iota)}^\iota \upsilon_{{\mc S}(\iota)}^\iota \,|\, \varepsilon_{{\mc S}(\iota)}^\iota, \upsilon_{{\mc S}(\iota)}^\iota\in \{\gz,\gu\}\cup \mi{GConj}_{{\mc L}\cup \tilde{\mbb{W}}},
                                                                                                                           \diamond_{{\mc S}(\iota)}^\iota\in \{\geql,\gleq,\gle\}, \iota\leq \lambda_{\mc S}^*<\gamma\leq \omega\}$,
or there exist $\varepsilon^*\gle \Cn^*\in \{\varepsilon_{{\mc S}(\iota)}^\iota\diamond_{{\mc S}(\iota)}^\iota \upsilon_{{\mc S}(\iota)}^\iota \,|\, \varepsilon_{{\mc S}(\iota)}^\iota, \upsilon_{{\mc S}(\iota)}^\iota\in \{\gz,\gu\}\cup \mi{GConj}_{{\mc L}\cup \tilde{\mbb{W}}},
                                                                                                                                                     \diamond_{{\mc S}(\iota)}^\iota\in \{\geql,\gleq,\gle\}, \iota\leq \lambda_{\mc S}^*<\gamma\leq \omega\}\subseteq \mi{GOrdCl}_{{\mc L}\cup \tilde{\mbb{W}}}$, 
$\varepsilon^*\in \{\gz\}\cup \mi{GConj}_{{\mc L}\cup \tilde{\mbb{W}}}$, $\Cn^*\in \mi{GConj}_{{\mc L}\cup \tilde{\mbb{W}}}$, and $a^*\in \mi{atoms}(\Cn^*)\cup \mi{qatoms}(\Cn^*)$ satisfying 
$a^*\geql \gz\in \{\varepsilon_{{\mc S}(\iota)}^\iota\diamond_{{\mc S}(\iota)}^\iota \upsilon_{{\mc S}(\iota)}^\iota \,|\, \varepsilon_{{\mc S}(\iota)}^\iota, \upsilon_{{\mc S}(\iota)}^\iota\in \{\gz,\gu\}\cup \mi{GConj}_{{\mc L}\cup \tilde{\mbb{W}}},
                                                                                                                           \diamond_{{\mc S}(\iota)}^\iota\in \{\geql,\gleq,\gle\}, \iota\leq \lambda_{\mc S}^*<\gamma\leq \omega\}$;
there exists a contradiction of $\{\varepsilon_{{\mc S}(\iota)}^\iota\diamond_{{\mc S}(\iota)}^\iota \upsilon_{{\mc S}(\iota)}^\iota \,|\, \varepsilon_{{\mc S}(\iota)}^\iota, \upsilon_{{\mc S}(\iota)}^\iota\in \{\gz,\gu\}\cup \mi{GConj}_{{\mc L}\cup \tilde{\mbb{W}}},
                                                                                                                                           \diamond_{{\mc S}(\iota)}^\iota\in \{\geql,\gleq,\gle\}, \iota\leq \lambda_{\mc S}^*<\gamma\leq \omega\}\subseteq \mi{GOrdCl}_{{\mc L}\cup \tilde{\mbb{W}}}$.
We put $T_j=\{{\mc S}|_{\lambda_{\mc S}^*+1} \,|\, {\mc S}\in {\mc S}\mi{el}(\{\{j \,|\, j\leq m_\iota\}_\iota \,|\, \iota<\gamma\}), {\mc S}(0)=j\}\neq \emptyset$, $j=0,\dots,m_0$.
We put 
\begin{alignat*}{1}
& {\mc S}_j^* : \gamma\longrightarrow \bigcup \{\{j \,|\, j\leq m_\iota\}_\iota \,|\, \iota<\gamma\}; \\[1mm] 
& {\mc S}_j^*(\iota)=\left\{\begin{array}{ll}
                            j\in \{j \,|\, j\leq m_0\}_0         &\ \text{\it if}\ \iota=0<\gamma, \\[1mm]
                            0\in \{j \,|\, j\leq m_\iota\}_\iota &\ \text{\it if}\ 1\leq \iota<\gamma;
                            \end{array}
                     \right. \\[1mm]
& j=0,\dots,m_0. 
\end{alignat*}
Note that for all $j\leq m_0$,
${\mc S}_j^*\in {\mc S}\mi{el}(\{\{j \,|\, j\leq m_\iota\}_\iota \,|\, \iota<\gamma\})$, ${\mc S}_j^*(0)=j$, 
${\mc S}_j^*|_{\lambda_{{\mc S}_j^*}^*+1}\in T_j\neq \emptyset$. 
Hence, for all $j\leq m_0$, 
$T_j$ forms a labelled rooted (arborescence) tree; 
the root of $T_j$ (in the $0$th level) is labelled with $j\leq m_0$;
a vertex in the $\iota$th level, $1\leq \iota<\gamma$, is labelled with $j'\leq m_\iota$;
$T_j$ consists of the branches ${\mc S}|_{\lambda_{\mc S}^*+1}\in T_j$, ${\mc S}\in {\mc S}\mi{el}(\{\{j \,|\, j\leq m_\iota\}_\iota \,|\, \iota<\gamma\})$;
every inner vertex in the $\iota$th level, $\iota<\iota+1<\gamma$, has at most $m_{\iota+1}+1$ successor vertices;
$T_j$ is a finitely generated tree;
for all ${\mc S}|_{\lambda_{\mc S}^*+1}\in T_j$, ${\mc S}\in {\mc S}\mi{el}(\{\{j \,|\, j\leq m_\iota\}_\iota \,|\, \iota<\gamma\})$, 
$\lambda_{\mc S}^*<\gamma\leq \omega$, $\lambda_{\mc S}^*+1<\omega$;
${\mc S}|_{\lambda_{\mc S}^*+1} : \lambda_{\mc S}^*+1\longrightarrow \bigcup \{\{j \,|\, j\leq m_\iota\}_\iota \,|\, \iota\leq \lambda_{\mc S}^*<\gamma\leq \omega\}$ is 
a finite mapping and a finite branch of $T_j$;
by K\"{o}nig's Lemma for $T_j$, $T_j$ is a finite tree and a finite set;
there exists $\eta_j^*=\mi{max}\{\lambda_{\mc S}^* \,|\, {\mc S}|_{\lambda_{\mc S}^*+1}\in T_j, {\mc S}\in {\mc S}\mi{el}(\{\{j \,|\, j\leq m_\iota\}_\iota \,|\, \iota<\gamma\})\}<\gamma\leq \omega$;
there exists $\eta^*=\mi{max}(\eta_0^*,\dots,\eta_{m_0}^*)<\gamma\leq \omega$;
for all ${\mc S}\in {\mc S}\mi{el}(\{\{j \,|\, j\leq m_\iota\}_\iota \,|\, \iota<\gamma\})$,
${\mc S}|_{\lambda_{\mc S}^*+1}\in T_{{\mc S}(0)}$, $\lambda_{\mc S}^*\leq \eta_{{\mc S}(0)}^*\leq \eta^*$;
there exists a contradiction of $\{\varepsilon_{{\mc S}(\iota)}^\iota\diamond_{{\mc S}(\iota)}^\iota \upsilon_{{\mc S}(\iota)}^\iota \,|\, \varepsilon_{{\mc S}(\iota)}^\iota, \upsilon_{{\mc S}(\iota)}^\iota\in \{\gz,\gu\}\cup \mi{GConj}_{{\mc L}\cup \tilde{\mbb{W}}},
                                                                                                                                           \diamond_{{\mc S}(\iota)}^\iota\in \{\geql,\gleq,\gle\}, \iota\leq \lambda_{\mc S}^*<\gamma\leq \omega\}\subseteq
                                 \{\varepsilon_{{\mc S}(\iota)}^\iota\diamond_{{\mc S}(\iota)}^\iota \upsilon_{{\mc S}(\iota)}^\iota \,|\, \varepsilon_{{\mc S}(\iota)}^\iota, \upsilon_{{\mc S}(\iota)}^\iota\in \{\gz,\gu\}\cup \mi{GConj}_{{\mc L}\cup \tilde{\mbb{W}}},
                                                                                                                                           \diamond_{{\mc S}(\iota)}^\iota\in \{\geql,\gleq,\gle\}, \iota\leq \eta^*<\gamma\leq \omega\}\subseteq \mi{GOrdCl}_{{\mc L}\cup \tilde{\mbb{W}}}$;
for all ${\mc S}\in {\mc S}\mi{el}(\{\{j \,|\, j\leq m_\iota\}_\iota \,|\, \iota\leq \eta^*<\gamma\leq \omega\})$,
there exist a contradiction of $\{\varepsilon_{{\mc S}(\iota)}^\iota\diamond_{{\mc S}(\iota)}^\iota \upsilon_{{\mc S}(\iota)}^\iota \,|\, \varepsilon_{{\mc S}(\iota)}^\iota, \upsilon_{{\mc S}(\iota)}^\iota\in \{\gz,\gu\}\cup \mi{GConj}_{{\mc L}\cup \tilde{\mbb{W}}},
                                                                                                                                          \diamond_{{\mc S}(\iota)}^\iota\in \{\geql,\gleq,\gle\}, \iota\leq \eta^*<\gamma\leq \omega\}\subseteq \mi{GOrdCl}_{{\mc L}\cup \tilde{\mbb{W}}}$;
$\{\bigvee_{j=0}^{m_\iota} \varepsilon_j^\iota\diamond_j^\iota \upsilon_j^\iota \,|\, \varepsilon_j^\iota, \upsilon_j^\iota\in \{\gz,\gu\}\cup \mi{GConj}_{{\mc L}\cup \tilde{\mbb{W}}},
                                                                                      \diamond_j^\iota\in \{\geql,\gleq,\gle\}, \iota\leq \eta^*<\gamma\leq \omega\}\subseteq
 \mi{clo}^{\mc H}(S)=\{\bigvee_{j=0}^{m_\iota} \varepsilon_j^\iota\diamond_j^\iota \upsilon_j^\iota \,|\, \varepsilon_j^\iota, \upsilon_j^\iota\in \{\gz,\gu\}\cup \mi{GConj}_{{\mc L}\cup \tilde{\mbb{W}}},
                                                                                                          \diamond_j^\iota\in \{\geql,\gleq,\gle\}, \iota<\gamma\}$;
by Lemma \ref{le7} for $\{\bigvee_{j=0}^{m_\iota} \varepsilon_j^\iota\diamond_j^\iota \upsilon_j^\iota \,|\, \varepsilon_j^\iota, \upsilon_j^\iota\in \{\gz,\gu\}\cup \mi{GConj}_{{\mc L}\cup \tilde{\mbb{W}}},
                                                                                                             \diamond_j^\iota\in \{\geql,\gleq,\gle\}, \iota\leq \eta^*<\gamma\leq \omega\}$,
$\square\in \mi{clo}^{\mc H}(S)$, which is a contradiction with $\square\not\in \mi{clo}^{\mc H}(S)$;
there exists ${\mc S}^*\in {\mc S}\mi{el}(\{\{j \,|\, j\leq m_\iota\}_\iota \,|\, \iota<\gamma\})$ satisfying that there does not exist a contradiction 
of $\{\varepsilon_{{\mc S}^*(\iota)}^\iota\diamond_{{\mc S}^*(\iota)}^\iota \upsilon_{{\mc S}^*(\iota)}^\iota \,|\, \varepsilon_{{\mc S}^*(\iota)}^\iota, \upsilon_{{\mc S}^*(\iota)}^\iota\in \{\gz,\gu\}\cup \mi{GConj}_{{\mc L}\cup \tilde{\mbb{W}}},
                                                                                                                    \diamond_{{\mc S}^*(\iota)}^\iota\in \{\geql,\gleq,\gle\}, \iota<\gamma\}\subseteq \mi{GOrdCl}_{{\mc L}\cup \tilde{\mbb{W}}}$.
\qed
\end{proof}

\subsection{Full proof of Case 1 (the base case) of the statement (\ref{eq8f}) of Theorem \ref{T3}} 
\label{S7.8}

\begin{proof}   
Case 1 (the base case):
$\alpha=0$.
${\mc V}_0=\{(\gz,0),(\gu,1)\}\cup \{(c,\underline{c}) \,|\, c\in \mi{tcons}(\mbb{S})\cap \overline{C}_{\mc L}\}$,
$\delta[0]=\emptyset$,
$\{\gz,\gu\}\subseteq \mi{tcons}(\mbb{S})\subseteq \{\gz,\gu\}\cup \overline{C}_{\mc L}$,
$\mi{dom}({\mc V}_0)=\{\gz,\gu\}\cup (\mi{tcons}(\mbb{S})\cap \overline{C}_{\mc L})=(\mi{tcons}(\mbb{S})\cap \{\gz,\gu\})\cup (\mi{tcons}(\mbb{S})\cap \overline{C}_{\mc L})=
                     \mi{tcons}(\mbb{S})\cap (\{\gz,\gu\}\cup \overline{C}_{\mc L})=\mi{tcons}(\mbb{S})\cup \delta[0]=
                     \mi{tcons}(\mbb{S})\subseteq {\mc A}$,
${\mc V}_0(\gz)=0$, ${\mc V}_0(\gu)=1$; 
for all $c\in \mi{tcons}(\mbb{S})\cap \overline{C}_{\mc L}$, ${\mc V}_0(c)=\underline{c}\in C_{\mc L}\subseteq (0,1)$;
${\mc V}_0$ is a partial valuation ${\mc V}_0 : \mi{tcons}(\mbb{S})\cup \delta[0]\longrightarrow [0,1]$;
(a) holds.

For all $\beta\leq \alpha=0$, $\beta=0$, ${\mc V}_\beta={\mc V}_\alpha={\mc V}_0$;
(b) holds.

For all $\varepsilon_1, \varepsilon_2\in \{\gu\}\cup \mi{GConj}_{{\mc A}^\gu}^{{\mc L}\cup \tilde{\mbb{W}}^*}$ satisfying 
$\mi{atoms}(\varepsilon_1)\cup \mi{qatoms}(\varepsilon_1), \mi{atoms}(\varepsilon_2)\cup \mi{qatoms}(\varepsilon_2)\subseteq \mi{dom}({\mc V}_0)=\mi{tcons}(\mbb{S})$,
$\mi{atoms}(\varepsilon_1)=\mi{qatoms}(\varepsilon_1)=\mi{atoms}(\varepsilon_2)=\mi{qatoms}(\varepsilon_2)=\emptyset$;                     
for both $i$,
either $\varepsilon_i=\gu$,
or $\varepsilon_i\in \mi{GConj}_{{\mc A}^\gu}^{{\mc L}\cup \tilde{\mbb{W}}^*}$,
$\mi{atoms}(\varepsilon_i)\cup \mi{tcons}(\varepsilon_i)\cup \mi{qatoms}(\varepsilon_i)\subseteq {\mc A}^\gu=\mi{atoms}(\mbb{S})\cup \{\gu\}\cup (\mi{tcons}(\mbb{S})\cap \overline{C}_{\mc L})\cup \mi{qatoms}(\mbb{S})$,
$\mi{tcons}(\varepsilon_i)\subseteq \mi{tcons}(\mbb{S})\cap \overline{C}_{\mc L}$,
$\mi{atoms}(\varepsilon_i)\cup \mi{tcons}(\varepsilon_i)\cup \mi{qatoms}(\varepsilon_i)\subseteq \mi{tcons}(\mbb{S})\cap \overline{C}_{\mc L}$,
$\varepsilon_i\in \mi{GConj}_{\mi{tcons}(\mbb{S})\cap \overline{C}_{\mc L}}^{\mc L}$;
$\varepsilon_1, \varepsilon_2\in \{\gu\}\cup \mi{GConj}_{\mi{tcons}(\mbb{S})\cap \overline{C}_{\mc L}}^{\mc L}$.
Let $\varepsilon_1, \varepsilon_2\in \{\gu\}\cup \mi{GConj}_{{\mc A}^\gu}^{{\mc L}\cup \tilde{\mbb{W}}^*}$ satisfying
$\mi{atoms}(\varepsilon_1)\cup \mi{qatoms}(\varepsilon_1), \mi{atoms}(\varepsilon_2)\cup \mi{qatoms}(\varepsilon_2)\subseteq \mi{dom}({\mc V}_0)$, and
$\varepsilon_1\diamond \varepsilon_2\in \mi{clo}$, $\diamond\in \{\geql,\gleq,\gle\}$.
Then $\varepsilon_1, \varepsilon_2\in \{\gu\}\cup \mi{GConj}_{\mi{tcons}(\mbb{S})\cap \overline{C}_{\mc L}}^{\mc L}$.
We get three cases for $\diamond\in \{\geql,\gleq,\gle\}$.

Case 1.1:
$\diamond=\geql$.
Then $\varepsilon_1\diamond \varepsilon_2=\varepsilon_1\geql \varepsilon_2\in \mi{clo}$.
We get three cases for $\varepsilon_1$ and $\varepsilon_2$.

Case 1.1.1:
$\varepsilon_1=\varepsilon_2=\gu$.
Then $\|\varepsilon_1\|^{{\mc V}_0}=\|\varepsilon_2\|^{{\mc V}_0}=\|\gu\|^{{\mc V}_0}=1$;
(c) holds.

Case 1.1.2:
$\varepsilon_1=\gu$ and $\varepsilon_2=\Cn$, or $\varepsilon_1=\Cn$ and $\varepsilon_2=\gu$,
$\Cn\in \mi{GConj}_{\mi{tcons}(\mbb{S})\cap \overline{C}_{\mc L}}^{\mc L}=\mi{GConj}_{\mi{tcons}(S)\cap \overline{C}_{\mc L}}^{\mc L}$.
Then $\mi{atoms}(\Cn)\cup \mi{tcons}(\Cn)\cup \mi{qatoms}(\Cn)\subseteq \mi{tcons}(S)\cap \overline{C}_{\mc L}$,
$\mi{tcons}(\Cn)\subseteq \mi{tcons}(S)\cap \overline{C}_{\mc L}$,
$\Cn=c_0^{r_0}\swedge\cdots\swedge c_n^{r_n}$, $c_i\in \mi{tcons}(S)\cap \overline{C}_{\mc L}$; 
for all $i<i'\leq n$, $c_i\neq c_{i'}$; 
$r_i\in \mbb{Q}^+$;
for all $c\in \mi{tcons}(\Cn)\subseteq \mi{tcons}(S)\cap \overline{C}_{\mc L}$,
$\mi{atoms}(c\gle \gu)\cup \mi{tcons}(c\gle \gu)\cup \mi{qatoms}(c\gle \gu)=\mi{tcons}(c\gle \gu)=\{\gu,c\}\subseteq \{\gu\}\cup \mi{tcons}(\Cn)\subseteq 
                                                                            \{\gu\}\cup (\mi{tcons}(S)\cap \overline{C}_{\mc L})$,
$c\gle \gu\in \mi{GOrdLit}_{\{\gu\}\cup (\mi{tcons}(S)\cap \overline{C}_{\mc L})}^{\mc L}$;
$\{c\gle \gu \,|\, c\in \mi{tcons}(\Cn)\}\subseteq \{c\gle \gu \,|\, c\in \mi{tcons}(S)\cap \overline{C}_{\mc L}\}\subseteq 
                                                   \mi{ordtcons}(S)\cap \mi{GOrdCl}_{\{\gu\}\cup (\mi{tcons}(S)\cap \overline{C}_{\mc L})}^{\mc L}$,
$\langle \{c\gle \gu \,|\, c\in \mi{tcons}(\Cn)\}\rangle\subseteq \langle \mi{ordtcons}(S)\rangle\cap \mi{GLit}_{\{\gu\}\cup (\mi{tcons}(S)\cap \overline{C}_{\mc L})}^{\mc L}\underset{\text{(\ref{eq8aa})}}{\subseteq} 
                                                                  \mi{clo}$;
either $\varepsilon_1\geql \varepsilon_2=\gu\geql \Cn\in \mi{clo}$, 
or $\varepsilon_1\geql \varepsilon_2=\Cn\geql \gu\in \mi{clo}$, $\gu\geql \Cn\underset{\text{(\ref{eq8b})}}{\in} \mi{clo}$;
$\gu\geql \Cn\in \mi{clo}$;
for all $i\leq n$, 
$c_i\in \mi{tcons}(\Cn)$, $c_i\gle \gu\in \langle \{c\gle \gu \,|\, c\in \mi{tcons}(\Cn)\}\rangle\subseteq \mi{clo}$, 
$(c_i\gle \gu)^{r_i}=c_i^{r_i}\gle \gu\underset{\text{(\ref{eq8d})}}{\in} \mi{clo}$;
$\Cn\gle \gu=c_0^{r_0}\swedge\cdots\swedge c_n^{r_n}\gle \gu=(\bigmult_{i=0}^n c_i^{r_i})\gle \gu=
 \mi{reduced}(\bigmult_{i=0}^n (c_i^{r_i}\gle \gu))=\mi{reduced}((\bigmult_{i=0}^n c_i^{r_i})\gle \gu)\overset{\text{(\ref{eq7k})}}{\underset{\text{(\ref{eq8c})}}{\in}} \mi{clo}$,
$\mi{reduced}((\gu\geql \Cn)\mult (\Cn\gle \gu))=\mi{reduced}(\Cn\gle \Cn)=\gu\gle \gu\underset{\text{(\ref{eq8c})}}{\in} \mi{clo}$,
$\{\gz,\gu\}\subseteq {\mc A}$;
$\gu\gle \gu\in \mi{GLit}_{\mc A}^{{\mc L}\cup \tilde{\mbb{W}}^*}$ is a contradiction;
$\gu\gle \gu\underset{\text{(\ref{eq8a})}}{\not\in} \mi{clo}$, which is a contradiction.

Case 1.1.3:
$\varepsilon_1, \varepsilon_2\in \mi{GConj}_{\mi{tcons}(\mbb{S})\cap \overline{C}_{\mc L}}^{\mc L}=\mi{GConj}_{\mi{tcons}(S)\cap \overline{C}_{\mc L}}^{\mc L}$.
Then, for both $i$, 
$\mi{atoms}(\varepsilon_i)\cup \mi{tcons}(\varepsilon_i)\cup \mi{qatoms}(\varepsilon_i)\subseteq \mi{tcons}(S)\cap \overline{C}_{\mc L}$, 
$\mi{tcons}(\varepsilon_i)\subseteq \overline{C}_{\mc L}$;
$\varepsilon_1\geql \varepsilon_2\in \mi{clo}$,
$\mi{tcons}(\varepsilon_1)\cap \mi{tcons}(\varepsilon_2)=
 (\mi{tcons}(\varepsilon_1)\cap \overline{C}_{\mc L})\cap (\mi{tcons}(\varepsilon_2)\cap \overline{C}_{\mc L})\overset{\text{(\ref{eq8aaa})}}{=\!\!=} \emptyset$,
$\underline{\varepsilon_1}, \underline{\varepsilon_2}\in (0,1)$.
We get three cases for $\underline{\varepsilon_1}$ and $\underline{\varepsilon_2}$.

Case 1.1.3.1:
$\underline{\varepsilon_1}<\underline{\varepsilon_2}$.
Then $\varepsilon_1\geql \varepsilon_2\in \mi{clo}$, $\varepsilon_2\geql \varepsilon_1\underset{\text{(\ref{eq8b})}}{\in} \mi{clo}$,
$\mi{tcons}(\varepsilon_1)\cap \mi{tcons}(\varepsilon_2)=\emptyset$,
$\varepsilon_1\gle \varepsilon_2\in \mi{ordtcons}(S)$,
$\varepsilon_1\gle \varepsilon_2\in \langle \mi{ordtcons}(S)\rangle$,
$\varepsilon_1\gle \varepsilon_2\in \mi{GLit}_{\{\gu\}\cup (\mi{tcons}(S)\cap \overline{C}_{\mc L})}^{\mc L}$,
$\varepsilon_1\gle \varepsilon_2\in \langle \mi{ordtcons}(S)\rangle\cap \mi{GLit}_{\{\gu\}\cup (\mi{tcons}(S)\cap \overline{C}_{\mc L})}^{\mc L}\underset{\text{(\ref{eq8aa})}}{\subseteq} \mi{clo}$,
$\mi{reduced}((\varepsilon_2\geql \varepsilon_1)\mult (\varepsilon_1\gle \varepsilon_2))=\mi{reduced}((\varepsilon_1\mult \varepsilon_2)\gle (\varepsilon_1\mult \varepsilon_2))=\gu\gle \gu\underset{\text{(\ref{eq8c})}}{\in} \mi{clo}$,
$\{\gz,\gu\}\subseteq {\mc A}$;
$\gu\gle \gu\in \mi{GLit}_{\mc A}^{{\mc L}\cup \tilde{\mbb{W}}^*}$ is a contradiction;
$\gu\gle \gu\underset{\text{(\ref{eq8a})}}{\not\in} \mi{clo}$, which is a contradiction.

Case 1.1.3.2:
$\underline{\varepsilon_1}=\underline{\varepsilon_2}$.
Then $\|\varepsilon_1\|^{{\mc V}_0}=\underline{\varepsilon_1}=\|\varepsilon_2\|^{{\mc V}_0}=\underline{\varepsilon_2}$;
(c) holds.

Case 1.1.3.3:
$\underline{\varepsilon_2}<\underline{\varepsilon_1}$.
Then $\varepsilon_1\geql \varepsilon_2\in \mi{clo}$, 
$\mi{tcons}(\varepsilon_1)\cap \mi{tcons}(\varepsilon_2)=\emptyset$,
$\varepsilon_2\gle \varepsilon_1\in \mi{ordtcons}(S)$,
$\varepsilon_2\gle \varepsilon_1\in \langle \mi{ordtcons}(S)\rangle$,
$\varepsilon_2\gle \varepsilon_1\in \mi{GLit}_{\{\gu\}\cup (\mi{tcons}(S)\cap \overline{C}_{\mc L})}^{\mc L}$,
$\varepsilon_2\gle \varepsilon_1\in \langle \mi{ordtcons}(S)\rangle\cap \mi{GLit}_{\{\gu\}\cup (\mi{tcons}(S)\cap \overline{C}_{\mc L})}^{\mc L}\underset{\text{(\ref{eq8aa})}}{\subseteq} \mi{clo}$,
$\mi{reduced}((\varepsilon_1\geql \varepsilon_2)\mult (\varepsilon_2\gle \varepsilon_1))=\mi{reduced}((\varepsilon_1\mult \varepsilon_2)\gle (\varepsilon_1\mult \varepsilon_2))=\gu\gle \gu\underset{\text{(\ref{eq8c})}}{\in} \mi{clo}$,
$\{\gz,\gu\}\subseteq {\mc A}$;
$\gu\gle \gu\in \mi{GLit}_{\mc A}^{{\mc L}\cup \tilde{\mbb{W}}^*}$ is a contradiction;
$\gu\gle \gu\underset{\text{(\ref{eq8a})}}{\not\in} \mi{clo}$, which is a contradiction.

So, in all Cases 1.1.1--1.1.3, (c) holds.

Case 1.2:
$\diamond=\gleq$.
Then $\varepsilon_1\diamond \varepsilon_2=\varepsilon_1\gleq \varepsilon_2\in \mi{clo}$.
We get three cases for $\varepsilon_1$ and $\varepsilon_2$.

Case 1.2.1:
$\varepsilon_2=\gu$.
Then $\|\varepsilon_1\|^{{\mc V}_0}\leq \|\varepsilon_2\|^{{\mc V}_0}=\|\gu\|^{{\mc V}_0}=1$;
(d) holds.

Case 1.2.2:
$\varepsilon_1=\gu$ and $\varepsilon_2\in \mi{GConj}_{\mi{tcons}(\mbb{S})\cap \overline{C}_{\mc L}}^{\mc L}=\mi{GConj}_{\mi{tcons}(S)\cap \overline{C}_{\mc L}}^{\mc L}$.
Then $\mi{atoms}(\varepsilon_2)\cup \mi{tcons}(\varepsilon_2)\cup \mi{qatoms}(\varepsilon_2)\subseteq \mi{tcons}(S)\cap \overline{C}_{\mc L}$,
$\mi{tcons}(\varepsilon_2)\subseteq \mi{tcons}(S)\cap \overline{C}_{\mc L}$,
$\varepsilon_2=c_0^{r_0}\swedge\cdots\swedge c_n^{r_n}$, $c_i\in \mi{tcons}(S)\cap \overline{C}_{\mc L}$;
for all $i<i'\leq n$, $c_i\neq c_{i'}$;
$r_i\in \mbb{Q}^+$;
for all $c\in \mi{tcons}(\varepsilon_2)\subseteq \mi{tcons}(S)\cap \overline{C}_{\mc L}$,
$\mi{atoms}(c\gle \gu)\cup \mi{tcons}(c\gle \gu)\cup \mi{qatoms}(c\gle \gu)=\mi{tcons}(c\gle \gu)=\{\gu,c\}\subseteq \{\gu\}\cup \mi{tcons}(\varepsilon_2)\subseteq 
                                                                            \{\gu\}\cup (\mi{tcons}(S)\cap \overline{C}_{\mc L})$,
$c\gle \gu\in \mi{GOrdLit}_{\{\gu\}\cup (\mi{tcons}(S)\cap \overline{C}_{\mc L})}^{\mc L}$;
$\{c\gle \gu \,|\, c\in \mi{tcons}(\varepsilon_2)\}\subseteq \{c\gle \gu \,|\, c\in \mi{tcons}(S)\cap \overline{C}_{\mc L}\}\subseteq 
                                                             \mi{ordtcons}(S)\cap \mi{GOrdCl}_{\{\gu\}\cup (\mi{tcons}(S)\cap \overline{C}_{\mc L})}^{\mc L}$,
$\langle \{c\gle \gu \,|\, c\in \mi{tcons}(\varepsilon_2)\}\rangle\subseteq \langle \mi{ordtcons}(S)\rangle\cap \mi{GLit}_{\{\gu\}\cup (\mi{tcons}(S)\cap \overline{C}_{\mc L})}^{\mc L}\underset{\text{(\ref{eq8aa})}}{\subseteq} 
                                                                            \mi{clo}$,
$\varepsilon_1\gleq \varepsilon_2=\gu\gleq \varepsilon_2\in \mi{clo}$;
for all $i\leq n$, 
$c_i\in \mi{tcons}(\varepsilon_2)$, $c_i\gle \gu\in \langle \{c\gle \gu \,|\, c\in \mi{tcons}(\varepsilon_2)\}\rangle\subseteq \mi{clo}$, 
$(c_i\gle \gu)^{r_i}=c_i^{r_i}\gle \gu\underset{\text{(\ref{eq8d})}}{\in} \mi{clo}$;
$\varepsilon_2\gle \gu=c_0^{r_0}\swedge\cdots\swedge c_n^{r_n}\gle \gu=(\bigmult_{i=0}^n c_i^{r_i})\gle \gu=
 \mi{reduced}(\bigmult_{i=0}^n (c_i^{r_i}\gle \gu))=\mi{reduced}((\bigmult_{i=0}^n c_i^{r_i})\gle \gu)\overset{\text{(\ref{eq7k})}}{\underset{\text{(\ref{eq8c})}}{\in}} \mi{clo}$,
$\mi{reduced}((\gu\gleq \varepsilon_2)\mult (\varepsilon_2\gle \gu))=\mi{reduced}(\varepsilon_2\gle \varepsilon_2)=\gu\gle \gu\underset{\text{(\ref{eq8c})}}{\in} \mi{clo}$,
$\{\gz,\gu\}\subseteq {\mc A}$;
$\gu\gle \gu\in \mi{GLit}_{\mc A}^{{\mc L}\cup \tilde{\mbb{W}}^*}$ is a contradiction;
$\gu\gle \gu\underset{\text{(\ref{eq8a})}}{\not\in} \mi{clo}$, which is a contradiction.

Case 1.2.3:
$\varepsilon_1, \varepsilon_2\in \mi{GConj}_{\mi{tcons}(\mbb{S})\cap \overline{C}_{\mc L}}^{\mc L}=\mi{GConj}_{\mi{tcons}(S)\cap \overline{C}_{\mc L}}^{\mc L}$.
Then, for both $i$, 
$\mi{atoms}(\varepsilon_i)\cup \mi{tcons}(\varepsilon_i)\cup \mi{qatoms}(\varepsilon_i)\subseteq \mi{tcons}(S)\cap \overline{C}_{\mc L}$, 
$\mi{tcons}(\varepsilon_i)\subseteq \overline{C}_{\mc L}$;
$\varepsilon_1\gleq \varepsilon_2\in \mi{clo}$,
$\mi{tcons}(\varepsilon_1)\cap \mi{tcons}(\varepsilon_2)=
 (\mi{tcons}(\varepsilon_1)\cap \overline{C}_{\mc L})\cap (\mi{tcons}(\varepsilon_2)\cap \overline{C}_{\mc L})\overset{\text{(\ref{eq8aaa})}}{=\!\!=} \emptyset$,
$\underline{\varepsilon_1}, \underline{\varepsilon_2}\in (0,1)$.
We get two cases for $\underline{\varepsilon_1}$ and $\underline{\varepsilon_2}$.

Case 1.2.3.1:
$\underline{\varepsilon_1}\leq \underline{\varepsilon_2}$.
Then $\|\varepsilon_1\|^{{\mc V}_0}=\underline{\varepsilon_1}\leq \|\varepsilon_2\|^{{\mc V}_0}=\underline{\varepsilon_2}$;
(d) holds.

Case 1.2.3.2:
$\underline{\varepsilon_2}<\underline{\varepsilon_1}$.
Then $\varepsilon_1\gleq \varepsilon_2\in \mi{clo}$, 
$\mi{tcons}(\varepsilon_1)\cap \mi{tcons}(\varepsilon_2)=\emptyset$,
$\varepsilon_2\gle \varepsilon_1\in \mi{ordtcons}(S)$,
$\varepsilon_2\gle \varepsilon_1\in \langle \mi{ordtcons}(S)\rangle$,
$\varepsilon_2\gle \varepsilon_1\in \mi{GLit}_{\{\gu\}\cup (\mi{tcons}(S)\cap \overline{C}_{\mc L})}^{\mc L}$,
$\varepsilon_2\gle \varepsilon_1\in \langle \mi{ordtcons}(S)\rangle\cap \mi{GLit}_{\{\gu\}\cup (\mi{tcons}(S)\cap \overline{C}_{\mc L})}^{\mc L}\underset{\text{(\ref{eq8aa})}}{\subseteq} \mi{clo}$,
$\mi{reduced}((\varepsilon_1\gleq \varepsilon_2)\mult (\varepsilon_2\gle \varepsilon_1))=\mi{reduced}((\varepsilon_1\mult \varepsilon_2)\gle (\varepsilon_1\mult \varepsilon_2))=\gu\gle \gu\underset{\text{(\ref{eq8c})}}{\in} \mi{clo}$,
$\{\gz,\gu\}\subseteq {\mc A}$;
$\gu\gle \gu\in \mi{GLit}_{\mc A}^{{\mc L}\cup \tilde{\mbb{W}}^*}$ is a contradiction;
$\gu\gle \gu\underset{\text{(\ref{eq8a})}}{\not\in} \mi{clo}$, which is a contradiction.

So, in all Cases 1.2.1--1.2.3, (d) holds.

Case 1.3:
$\diamond=\gle$.
Then $\varepsilon_1\diamond \varepsilon_2=\varepsilon_1\gle \varepsilon_2\in \mi{clo}$.
We get three cases for $\varepsilon_1$ and $\varepsilon_2$.

Case 1.3.1:
$\varepsilon_1=\gu$.
Then $\varepsilon_1, \varepsilon_2\in \{\gu\}\cup \mi{GConj}_{{\mc A}^\gu}^{{\mc L}\cup \tilde{\mbb{W}}^*}=\{\gu\}\cup \mi{GConj}_{\mc A}^{{\mc L}\cup \tilde{\mbb{W}}^*}\subseteq 
                                      \{\gz,\gu\}\cup \mi{GConj}_{\mc A}^{{\mc L}\cup \tilde{\mbb{W}}^*}$;
$\varepsilon_1\gle \varepsilon_2=\gu\gle \varepsilon_2\in \mi{GLit}_{\mc A}^{{\mc L}\cup \tilde{\mbb{W}}^*}$ is a contradiction;
$\varepsilon_1\gle \varepsilon_2\underset{\text{(\ref{eq8a})}}{\not\in} \mi{clo}$, which is a contradiction with $\varepsilon_1\gle \varepsilon_2\in \mi{clo}$.

Case 1.3.2:
$\varepsilon_1\in \mi{GConj}_{\mi{tcons}(\mbb{S})\cap \overline{C}_{\mc L}}^{\mc L}$ and $\varepsilon_2=\gu$. 
Then $\|\varepsilon_1\|^{{\mc V}_0}=\underline{\varepsilon_1}\in (0,1)$,
$\|\varepsilon_1\|^{{\mc V}_0}<\|\varepsilon_2\|^{{\mc V}_0}=\|\gu\|^{{\mc V}_0}=1$;
(e) holds.

Case 1.3.3:
$\varepsilon_1, \varepsilon_2\in \mi{GConj}_{\mi{tcons}(\mbb{S})\cap \overline{C}_{\mc L}}^{\mc L}=\mi{GConj}_{\mi{tcons}(S)\cap \overline{C}_{\mc L}}^{\mc L}$.
Then, for both $i$, 
$\mi{atoms}(\varepsilon_i)\cup \mi{tcons}(\varepsilon_i)\cup \mi{qatoms}(\varepsilon_i)\subseteq \mi{tcons}(S)\cap \overline{C}_{\mc L}$, 
$\mi{tcons}(\varepsilon_i)\subseteq \overline{C}_{\mc L}$;
$\varepsilon_1\gle \varepsilon_2\in \mi{clo}$,
$\mi{tcons}(\varepsilon_1)\cap \mi{tcons}(\varepsilon_2)=
 (\mi{tcons}(\varepsilon_1)\cap \overline{C}_{\mc L})\cap (\mi{tcons}(\varepsilon_2)\cap \overline{C}_{\mc L})\overset{\text{(\ref{eq8aaa})}}{=\!\!=} \emptyset$,
$\underline{\varepsilon_1}, \underline{\varepsilon_2}\in (0,1)$.
We get three cases for $\underline{\varepsilon_1}$ and $\underline{\varepsilon_2}$.

Case 1.3.3.1:
$\underline{\varepsilon_1}<\underline{\varepsilon_2}$.
Then $\|\varepsilon_1\|^{{\mc V}_0}=\underline{\varepsilon_1}<\|\varepsilon_2\|^{{\mc V}_0}=\underline{\varepsilon_2}$;
(e) holds.

Case 1.3.3.2:
$\underline{\varepsilon_1}=\underline{\varepsilon_2}$.
Then $\varepsilon_1\gle \varepsilon_2\in \mi{clo}$, 
$\mi{tcons}(\varepsilon_1)\cap \mi{tcons}(\varepsilon_2)=\emptyset$,
$\varepsilon_2\geql \varepsilon_1\in \mi{ordtcons}(S)$,
$\varepsilon_2\geql \varepsilon_1\in \langle \mi{ordtcons}(S)\rangle$,
$\varepsilon_2\geql \varepsilon_1\in \mi{GLit}_{\{\gu\}\cup (\mi{tcons}(S)\cap \overline{C}_{\mc L})}^{\mc L}$,
$\varepsilon_2\geql \varepsilon_1\in \langle \mi{ordtcons}(S)\rangle\cap \mi{GLit}_{\{\gu\}\cup (\mi{tcons}(S)\cap \overline{C}_{\mc L})}^{\mc L}\underset{\text{(\ref{eq8aa})}}{\subseteq} \mi{clo}$,
$\mi{reduced}((\varepsilon_1\gle \varepsilon_2)\mult (\varepsilon_2\geql \varepsilon_1))=\mi{reduced}((\varepsilon_1\mult \varepsilon_2)\gle (\varepsilon_1\mult \varepsilon_2))=\gu\gle \gu\underset{\text{(\ref{eq8c})}}{\in} \mi{clo}$,
$\{\gz,\gu\}\subseteq {\mc A}$;
$\gu\gle \gu\in \mi{GLit}_{\mc A}^{{\mc L}\cup \tilde{\mbb{W}}^*}$ is a contradiction;
$\gu\gle \gu\underset{\text{(\ref{eq8a})}}{\not\in} \mi{clo}$, which is a contradiction.

Case 1.3.3.3:
$\underline{\varepsilon_2}<\underline{\varepsilon_1}$.
Then $\varepsilon_1\gle \varepsilon_2\in \mi{clo}$, 
$\mi{tcons}(\varepsilon_1)\cap \mi{tcons}(\varepsilon_2)=\emptyset$,
$\varepsilon_2\gle \varepsilon_1\in \mi{ordtcons}(S)$,
$\varepsilon_2\gle \varepsilon_1\in \langle \mi{ordtcons}(S)\rangle$,
$\varepsilon_2\gle \varepsilon_1\in \mi{GLit}_{\{\gu\}\cup (\mi{tcons}(S)\cap \overline{C}_{\mc L})}^{\mc L}$,
$\varepsilon_2\gle \varepsilon_1\in \langle \mi{ordtcons}(S)\rangle\cap \mi{GLit}_{\{\gu\}\cup (\mi{tcons}(S)\cap \overline{C}_{\mc L})}^{\mc L}\underset{\text{(\ref{eq8aa})}}{\subseteq} \mi{clo}$,
$\mi{reduced}((\varepsilon_1\gle \varepsilon_2)\mult (\varepsilon_2\gle \varepsilon_1))=\mi{reduced}((\varepsilon_1\mult \varepsilon_2)\gle (\varepsilon_1\mult \varepsilon_2))=\gu\gle \gu\underset{\text{(\ref{eq8c})}}{\in} \mi{clo}$,
$\{\gz,\gu\}\subseteq {\mc A}$;
$\gu\gle \gu\in \mi{GLit}_{\mc A}^{{\mc L}\cup \tilde{\mbb{W}}^*}$ is a contradiction;
$\gu\gle \gu\underset{\text{(\ref{eq8a})}}{\not\in} \mi{clo}$, which is a contradiction.

So, in all Cases 1.3.1--1.3.3, (e) holds.
Thus, in all Cases 1.1--1.3, (c--e) hold.

For all $a\in \delta[\alpha]=\delta[0]=\emptyset\subseteq \mi{dom}({\mc V}_\alpha)$,
if $a\geql \gz\in \langle \mbb{S}\rangle$, then ${\mc V}_\alpha(a)=0$;
if $\gz\gle a\in \langle \mbb{S}\rangle$, then ${\mc V}_\alpha(a)\in (0,1]$;
(f) and (g) hold trivially.

Thus, in Case 1, (a--g) hold.
\qed
\end{proof}

\subsection{Full proof of the statement (\ref{eq8g}) of Theorem \ref{T3}} 
\label{S7.9}

\begin{proof}   
Let $\mbb{E}_{\alpha-1}\neq \emptyset$.
Then $\sigma_{\alpha-1}=\bigfvee \mbb{E}_{\alpha-1}$, and
there exists $l^*=\delta(\alpha-1)^{r^*}\geql \varepsilon^*\in \langle \mbb{S}\rangle\cup \mi{clo}$,
$r^*\in \mbb{Q}^+$, $\varepsilon^*\in \{\gz,\gu\}\cup \mi{GConj}_{\mc A}^{{\mc L}\cup \tilde{\mbb{W}}^*}$,
$\mi{atoms}(\varepsilon^*)\cup \mi{qatoms}(\varepsilon^*)\subseteq \mi{dom}({\mc V}_{\alpha-1})$, satisfying 
$\left(\|\varepsilon^*\|^{{\mc V}_{\alpha-1}}\right)^{\frac{1}{r^*}}\in \mbb{E}_{\alpha-1}$.
We distinguish two cases for $l^*\in \langle \mbb{S}\rangle\cup \mi{clo}$.

Case 2.1:
$l^*=\delta(\alpha-1)^{r^*}\geql \varepsilon^*\in \langle \mbb{S}\rangle-\mi{clo}$.
Then $\delta(\alpha-1)\in \mi{atoms}(\mbb{S})\cup \mi{qatoms}(\mbb{S})$,
$\delta(\alpha-1)^{r^*}\in \mi{GConj}_{{\mc A}^\gu}^{{\mc L}\cup \tilde{\mbb{W}}^*}=\mi{GConj}_{\mc A}^{{\mc L}\cup \tilde{\mbb{W}}^*}$;
by (\ref{eq8az}) for $\delta(\alpha-1)$, either $\delta(\alpha-1)\geql \gz\in \mbb{S}$ or $\gz\gle \delta(\alpha-1)\in \mbb{S}$.
We get two cases for $\delta(\alpha-1)$.

Case 2.1.1:
$\delta(\alpha-1)\geql \gz\in \mbb{S}$.
We get two cases for $\varepsilon^*$.

Case 2.1.1.1:
Either $\varepsilon^*=\gz$ or there exists $a^*\in \mi{atoms}(\varepsilon^*)\cup \mi{qatoms}(\varepsilon^*)$ such that $a^*\geql \gz\in \mbb{S}$.
Then either $\left(\|\varepsilon^*\|^{{\mc V}_{\alpha-1}}\right)^{\frac{1}{r^*}}=\left(\|\gz\|^{{\mc V}_{\alpha-1}}\right)^{\frac{1}{r^*}}=0$;
or $a^*\in \mi{atoms}(\varepsilon^*)\cup \mi{qatoms}(\varepsilon^*)\subseteq \mi{dom}({\mc V}_{\alpha-1})$,
$a^*\geql \gz\in \langle \mbb{S}\rangle$,
$\mi{dom}({\mc V}_{\alpha-1})=\mi{tcons}(\mbb{S})\cup \delta[\alpha-1]$,
$a^*\in \delta[\alpha-1]$;
by the induction hypothesis for $\alpha-1$, ${\mc V}_{\alpha-1}(a^*)\overset{\text{(f)}}{=\!\!=} 0$;
$\|\varepsilon^*\|^{{\mc V}_{\alpha-1}}=0$,
$\left(\|\varepsilon^*\|^{{\mc V}_{\alpha-1}}\right)^{\frac{1}{r^*}}=0$;
$\left(\|\varepsilon^*\|^{{\mc V}_{\alpha-1}}\right)^{\frac{1}{r^*}}=0$.
Let there exist $c\in \mbb{E}_{\alpha-1}$.
Then there exists $l=\delta(\alpha-1)^r\geql \varepsilon\in \langle \mbb{S}\rangle\cup \mi{clo}$,
$r\in \mbb{Q}^+$, $\varepsilon\in \{\gz,\gu\}\cup \mi{GConj}_{\mc A}^{{\mc L}\cup \tilde{\mbb{W}}^*}$,
$\mi{atoms}(\varepsilon)\cup \mi{qatoms}(\varepsilon)\subseteq \mi{dom}({\mc V}_{\alpha-1})$, such that
$c=\left(\|\varepsilon\|^{{\mc V}_{\alpha-1}}\right)^{\frac{1}{r}}$.
We get two cases for $l\in \langle \mbb{S}\rangle\cup \mi{clo}$.

Case 2.1.1.1.1:
$l=\delta(\alpha-1)^r\geql \varepsilon\in \langle \mbb{S}\rangle-\mi{clo}$.
Then $\delta(\alpha-1)\in \mi{atoms}(\mbb{S})\cup \mi{qatoms}(\mbb{S})$ and
$\delta(\alpha-1)^r\in \mi{GConj}_{\mc A}^{{\mc L}\cup \tilde{\mbb{W}}^*}$.
We get two cases for $\varepsilon$.

Case 2.1.1.1.1.1:
Either $\varepsilon=\gz$ or there exists $a^*\in \mi{atoms}(\varepsilon)\cup \mi{qatoms}(\varepsilon)$ such that $a^*\geql \gz\in \mbb{S}$.
Then either $\left(\|\varepsilon\|^{{\mc V}_{\alpha-1}}\right)^{\frac{1}{r}}=\left(\|\gz\|^{{\mc V}_{\alpha-1}}\right)^{\frac{1}{r}}=0$;
or $a^*\in \mi{atoms}(\varepsilon)\cup \mi{qatoms}(\varepsilon)\subseteq \mi{dom}({\mc V}_{\alpha-1})$,
$a^*\geql \gz\in \langle \mbb{S}\rangle$,
$\mi{dom}({\mc V}_{\alpha-1})=\mi{tcons}(\mbb{S})\cup \delta[\alpha-1]$,
$a^*\in \delta[\alpha-1]$;
by the induction hypothesis for $\alpha-1$, ${\mc V}_{\alpha-1}(a^*)\overset{\text{(f)}}{=\!\!=} 0$;
$\|\varepsilon\|^{{\mc V}_{\alpha-1}}=0$,
$\left(\|\varepsilon\|^{{\mc V}_{\alpha-1}}\right)^{\frac{1}{r}}=0$;
$c=\left(\|\varepsilon\|^{{\mc V}_{\alpha-1}}\right)^{\frac{1}{r}}=\left(\|\varepsilon^*\|^{{\mc V}_{\alpha-1}}\right)^{\frac{1}{r^*}}=0$.

Case 2.1.1.1.1.2:
$\varepsilon\neq \gz$, and for all $a\in \mi{atoms}(\varepsilon)\cup \mi{qatoms}(\varepsilon)$, $a\geql \gz\not\in \mbb{S}$.
Then $\varepsilon\in \{\gu\}\cup \mi{GConj}_{\mc A}^{{\mc L}\cup \tilde{\mbb{W}}^*}$,
$\delta(\alpha-1)^r\geql \varepsilon\in \langle \mbb{S}\rangle$,
$\varepsilon\geql \delta(\alpha-1)^r\in \mbb{S}$,
$\mi{atoms}(\varepsilon)\cup \mi{tcons}(\varepsilon)\cup \mi{qatoms}(\varepsilon)\subseteq {\mc A}=\mi{atoms}(\mbb{S})\cup \mi{tcons}(\mbb{S})\cup \mi{qatoms}(\mbb{S})$;
for all $a\in \mi{atoms}(\varepsilon)\cup \mi{qatoms}(\varepsilon)\subseteq \mi{atoms}(\mbb{S})\cup \mi{qatoms}(\mbb{S})$, $\gz\gle a\underset{\text{(\ref{eq8az})}}{\in} \mbb{S}$;
$\delta(\alpha-1)\geql \gz\in \mbb{S}$;
there exists a contradiction of $\mbb{S}$, which is a contradiction that there does not exist a contradiction of $\mbb{S}$.

Case 2.1.1.1.2:
$l=\delta(\alpha-1)^r\geql \varepsilon\in \mi{clo}$.
Then $\delta(\alpha-1)\in \mi{atoms}(\mbb{S})\cup \mi{qatoms}(\mbb{S})$,
$\delta(\alpha-1)\geql \gz\in \mbb{S}$,
$\gz\gle \delta(\alpha-1)\underset{\text{(\ref{eq8az})}}{\not\in} \mbb{S}$;
there exist $\{l_0,\dots,l_n\}\subseteq \mbb{S}$ being guarded with respect to $\mbb{S}$,
$\langle l_0\rangle,\dots,\langle l_n\rangle\in \langle \mbb{S}\rangle$, $r_0,\dots,r_n\in \mbb{Q}^+$ satisfying
$\delta(\alpha-1)^r\geql \varepsilon=\mi{reduced}(\bigmult_{i=0}^n \langle l_i\rangle^{r_i})\in \mi{clo}$;
$\mi{atoms}(\delta(\alpha-1))\cup \mi{qatoms}(\delta(\alpha-1))\subseteq 
 \mi{atoms}(\mi{reduced}(\bigmult_{i=0}^n \langle l_i\rangle^{r_i}))\cup \mi{qatoms}(\mi{reduced}(\bigmult_{i=0}^n \langle l_i\rangle^{r_i}))\underset{\text{(\ref{eq7g})}}{\subseteq}
 \mi{atoms}(\bigmult_{i=0}^n \langle l_i\rangle^{r_i})\cup \mi{qatoms}(\bigmult_{i=0}^n \langle l_i\rangle^{r_i})=
 \mi{atoms}(l_0,\dots,l_n)\cup \mi{qatoms}(l_0,\dots,l_n)$,
$\{\gz\gle a \,|\, a\in \mi{atoms}(\delta(\alpha-1))\cup \mi{qatoms}(\delta(\alpha-1))\}\subseteq \{\gz\gle a \,|\, a\in \mi{atoms}(l_0,\dots,l_n)\cup \mi{qatoms}(l_0,\dots,l_n)\}\subseteq \mbb{S}$,
$\gz\gle \delta(\alpha-1)\in \mbb{S}$, which is a contradiction with $\gz\gle \delta(\alpha-1)\not\in \mbb{S}$.

Case 2.1.1.2:
$\varepsilon^*\neq \gz$, and for all $a\in \mi{atoms}(\varepsilon^*)\cup \mi{qatoms}(\varepsilon^*)$, $a\geql \gz\not\in \mbb{S}$.
Then $\varepsilon^*\in \{\gu\}\cup \mi{GConj}_{\mc A}^{{\mc L}\cup \tilde{\mbb{W}}^*}$,
$\delta(\alpha-1)^{r^*}\geql \varepsilon^*\in \langle \mbb{S}\rangle$,
$\varepsilon^*\geql \delta(\alpha-1)^{r^*}\in \mbb{S}$,
$\mi{atoms}(\varepsilon^*)\cup \mi{tcons}(\varepsilon^*)\cup \mi{qatoms}(\varepsilon^*)\subseteq {\mc A}=\mi{atoms}(\mbb{S})\cup \mi{tcons}(\mbb{S})\cup \mi{qatoms}(\mbb{S})$;
for all $a\in \mi{atoms}(\varepsilon^*)\cup \mi{qatoms}(\varepsilon^*)\subseteq \mi{atoms}(\mbb{S})\cup \mi{qatoms}(\mbb{S})$, $\gz\gle a\underset{\text{(\ref{eq8az})}}{\in} \mbb{S}$;
$\delta(\alpha-1)\geql \gz\in \mbb{S}$;
there exists a contradiction of $\mbb{S}$, which is a contradiction that there does not exist a contradiction of $\mbb{S}$.

Case 2.1.2:
$\gz\gle \delta(\alpha-1)\in \mbb{S}$.
We get three cases for $\varepsilon^*$.

Case 2.1.2.1:
$\varepsilon^*=\gz$.
Then $\gz\gle \delta(\alpha-1)\in \mbb{S}$,
$\delta(\alpha-1)^{r^*}\geql \varepsilon^*=\delta(\alpha-1)^{r^*}\geql \gz\in \langle \mbb{S}\rangle$,
$\delta(\alpha-1)^{r^*}\geql \gz\in \mbb{S}$;
there exists a contradiction of $\mbb{S}$, which is a contradiction that there does not exist a contradiction of $\mbb{S}$.

Case 2.1.2.2:
There exists $a^*\in \mi{atoms}(\varepsilon^*)\cup \mi{qatoms}(\varepsilon^*)$ such that $a^*\geql \gz\in \mbb{S}$.
Then $\gz\gle \delta(\alpha-1)\in \mbb{S}$,
$\varepsilon^*\not\in \{\gz,\gu\}$,
$\varepsilon^*\in \mi{GConj}_{\mc A}^{{\mc L}\cup \tilde{\mbb{W}}^*}$,
$\delta(\alpha-1)^{r^*}\geql \varepsilon^*\in \langle \mbb{S}\rangle$,
$\delta(\alpha-1)^{r^*}\geql \varepsilon^*\in \mbb{S}$;
there exists a contradiction of $\mbb{S}$, which is a contradiction that there does not exist a contradiction of $\mbb{S}$.

Case 2.1.2.3:
$\varepsilon^*\neq \gz$, and for all $a\in \mi{atoms}(\varepsilon^*)\cup \mi{qatoms}(\varepsilon^*)$, $a\geql \gz\not\in \mbb{S}$.
Then $\delta(\alpha-1)^{r^*}\geql \varepsilon^*\in \langle \mbb{S}\rangle-\mi{clo}$,
$\varepsilon^*\in \{\gu\}\cup \mi{GConj}_{{\mc A}^\gu}^{{\mc L}\cup \tilde{\mbb{W}}^*}=\{\gu\}\cup \mi{GConj}_{\mc A}^{{\mc L}\cup \tilde{\mbb{W}}^*}$,
${\mc A}^\gu=\mi{atoms}(\mbb{S})\cup \{\gu\}\cup (\mi{tcons}(\mbb{S})\cap \overline{C}_{\mc L})\cup \mi{qatoms}(\mbb{S})\subseteq
             \mi{GAtom}_{{\mc L}\cup \tilde{\mbb{W}}^*}\cup \{\gu\}\cup \overline{C}_{\mc L}\cup \mi{GQAtom}_{{\mc L}\cup \tilde{\mbb{W}}^*}$,
$\delta(\alpha-1)^{r^*}\geql \varepsilon^*\in \mi{GOrdLit}_{{\mc A}^\gu}^{{\mc L}\cup \tilde{\mbb{W}}^*}\subseteq
                                              \mi{GOrdLit}_{\mi{GAtom}_{{\mc L}\cup \tilde{\mbb{W}}^*}\cup \{\gu\}\cup \overline{C}_{\mc L}\cup \mi{GQAtom}_{{\mc L}\cup \tilde{\mbb{W}}^*}}^{{\mc L}\cup \tilde{\mbb{W}}^*}$,
$\delta(\alpha-1)\in \mi{atoms}(\mbb{S})\cup \mi{qatoms}(\mbb{S})$,
$\delta(\alpha-1)\not\in \mi{dom}({\mc V}_{\alpha-1})\supseteq \mi{atoms}(\varepsilon^*)\cup \mi{qatoms}(\varepsilon^*)$,
$\delta(\alpha-1)^{r^*}\neq \varepsilon^*$;
$\delta(\alpha-1)^{r^*}\geql \varepsilon^*$ is not a contradiction or a tautology;
$\gz\gle \delta(\alpha-1)\in \mbb{S}$,
$\mi{atoms}(\varepsilon^*)\cup \mi{tcons}(\varepsilon^*)\cup \mi{qatoms}(\varepsilon^*)\subseteq {\mc A}^\gu=\mi{atoms}(\mbb{S})\cup \{\gu\}\cup (\mi{tcons}(\mbb{S})\cap \overline{C}_{\mc L})\cup \mi{qatoms}(\mbb{S})$;
for all $a\in \mi{atoms}(\varepsilon^*)\cup \mi{qatoms}(\varepsilon^*)\subseteq \mi{atoms}(\mbb{S})\cup \mi{qatoms}(\mbb{S})$, $\gz\gle a\underset{\text{(\ref{eq8az})}}{\in} \mbb{S}$;
$\{\delta(\alpha-1)^{r^*}\geql \varepsilon^*\}\subseteq \mbb{S}$ is guarded with respect to $\mbb{S}$;
$\delta(\alpha-1)^{r^*}\geql \varepsilon^*=\mi{reduced}(\delta(\alpha-1)^{r^*}\geql \varepsilon^*)\in \mi{clo}$, which is a contradiction with $\delta(\alpha-1)^{r^*}\geql \varepsilon^*\not\in \mi{clo}$.

So, in both Cases 2.1.1 and 2.1.2, 
$\mbb{E}_{\alpha-1}=\left\{\left(\|\varepsilon^*\|^{{\mc V}_{\alpha-1}}\right)^{\frac{1}{r^*}}\right\}$ is a singleton;
(a) holds.

\begin{equation*}
\sigma_{\alpha-1}=\bigfvee \mbb{E}_{\alpha-1}=\bigfvee \left\{\left(\|\varepsilon^*\|^{{\mc V}_{\alpha-1}}\right)^{\frac{1}{r^*}}\right\}=
                  \left(\|\varepsilon^*\|^{{\mc V}_{\alpha-1}}\right)^{\frac{1}{r^*}}=0;
\end{equation*}
(c) holds.

Case 2.2:
$l^*=\delta(\alpha-1)^{r^*}\geql \varepsilon^*\in \mi{clo}$.
Then there exist $\{l_0^*,\dots,l_{n^*}^*\}\subseteq \mbb{S}$ being guarded with respect to $\mbb{S}$,
$\langle l_0^*\rangle,\dots,\langle l_{n^*}^*\rangle\in \langle \mbb{S}\rangle$, $r_0^*,\dots,r_{n^*}^*\in \mbb{Q}^+$ satisfying
$l^*=\delta(\alpha-1)^{r^*}\geql \varepsilon^*=\mi{reduced}(\bigmult_{i=0}^{n^*} \langle l_i^*\rangle^{r_i^*})\in \mi{clo}\subseteq \mi{GLit}_{{\mc A}^\gu}^{{\mc L}\cup \tilde{\mbb{W}}^*}$;
$\delta(\alpha-1)\in \mi{atoms}(\mbb{S})\cup \mi{qatoms}(\mbb{S})$,
$\mi{atoms}(\delta(\alpha-1))\cup \mi{qatoms}(\delta(\alpha-1))\cup \mi{atoms}(\varepsilon^*)\cup \mi{qatoms}(\varepsilon^*)\subseteq 
 \mi{atoms}(\mi{reduced}(\bigmult_{i=0}^{n^*} \langle l_i^*\rangle^{r_i^*}))\cup \mi{qatoms}(\mi{reduced}(\bigmult_{i=0}^{n^*} \langle l_i^*\rangle^{r_i^*}))\underset{\text{(\ref{eq7g})}}{\subseteq}
 \mi{atoms}(\bigmult_{i=0}^{n^*} \langle l_i^*\rangle^{r_i^*})\cup \mi{qatoms}(\bigmult_{i=0}^{n^*} \langle l_i^*\rangle^{r_i^*})=
 \mi{atoms}(l_0^*,\dots,l_{n^*}^*)\cup \mi{qatoms}(l_0^*,\dots,l_{n^*}^*)$,
$\{\gz\gle a \,|\, a\in \mi{atoms}(\delta(\alpha-1))\cup \mi{qatoms}(\delta(\alpha-1))\cup \mi{atoms}(\varepsilon^*)\cup \mi{qatoms}(\varepsilon^*)\}\subseteq 
 \{\gz\gle a \,|\, a\in \mi{atoms}(l_0^*,\dots,l_{n^*}^*)\cup \mi{qatoms}(l_0^*,\dots,l_{n^*}^*)\}\subseteq \mbb{S}$,
$\gz\gle \delta(\alpha-1)\in \mbb{S}$,
$\varepsilon^*\in \{\gu\}\cup \mi{GConj}_{{\mc A}^\gu}^{{\mc L}\cup \tilde{\mbb{W}}^*}$,
$\mi{atoms}(\varepsilon^*)\cup \mi{tcons}(\varepsilon^*)\cup \mi{qatoms}(\varepsilon^*)\subseteq {\mc A}^\gu=\mi{atoms}(\mbb{S})\cup \{\gu\}\cup (\mi{tcons}(\mbb{S})\cap \overline{C}_{\mc L})\cup \mi{qatoms}(\mbb{S})$;
for all $c\in \mi{tcons}(\varepsilon^*)\subseteq \{\gu\}\cup (\mi{tcons}(\mbb{S})\cap \overline{C}_{\mc L})\subseteq \mi{dom}({\mc V}_{\alpha-1})$,
either $c=\gu$, ${\mc V}_{\alpha-1}(c)={\mc V}_{\alpha-1}(\gu)=1$,
or $c\in \mi{tcons}(\mbb{S})\cap \overline{C}_{\mc L}$, ${\mc V}_{\alpha-1}(c)=\underline{c}\in C_{\mc L}\subseteq (0,1)$;
${\mc V}_{\alpha-1}(c)\in (0,1]$;
for all $a\in \mi{atoms}(\varepsilon^*)\cup \mi{qatoms}(\varepsilon^*)\subseteq \mi{dom}({\mc V}_{\alpha-1})$,
$\gz\gle a\in \mbb{S}$, 
$\gz\gle a\in \langle \mbb{S}\rangle$,
$\mi{dom}({\mc V}_{\alpha-1})=\mi{tcons}(\mbb{S})\cup \delta[\alpha-1]$,
$a\in \delta[\alpha-1]$;
by the induction hypothesis for $\alpha-1$, ${\mc V}_{\alpha-1}(a)\underset{\text{(g)}}{\in} (0,1]$;
$\|\varepsilon^*\|^{{\mc V}_{\alpha-1}}\in (0,1]$.
Let there exist $c\in \mbb{E}_{\alpha-1}$.
Then there exists $l=\delta(\alpha-1)^r\geql \varepsilon\in \langle \mbb{S}\rangle\cup \mi{clo}$,
$r\in \mbb{Q}^+$, $\varepsilon\in \{\gz,\gu\}\cup \mi{GConj}_{\mc A}^{{\mc L}\cup \tilde{\mbb{W}}^*}$,
$\mi{atoms}(\varepsilon)\cup \mi{qatoms}(\varepsilon)\subseteq \mi{dom}({\mc V}_{\alpha-1})$, satisfying
$c=\left(\|\varepsilon\|^{{\mc V}_{\alpha-1}}\right)^{\frac{1}{r}}$;
$\delta(\alpha-1)\in \mi{atoms}(\mbb{S})\cup \mi{qatoms}(\mbb{S})$,
$\delta(\alpha-1), \delta(\alpha-1)^r\in \mi{GConj}_{{\mc A}^\gu}^{{\mc L}\cup \tilde{\mbb{W}}^*}=\mi{GConj}_{\mc A}^{{\mc L}\cup \tilde{\mbb{W}}^*}$.
We get two cases for $l\in \langle \mbb{S}\rangle\cup \mi{clo}$.

Case 2.2.1:
$l=\delta(\alpha-1)^r\geql \varepsilon\in \langle \mbb{S}\rangle-\mi{clo}$.
We get three cases for $\varepsilon$.

Case 2.2.1.1:
$\varepsilon=\gz$.
Then $\gz\gle \delta(\alpha-1)\in \mbb{S}$,
$\delta(\alpha-1)^r\geql \varepsilon=\delta(\alpha-1)^r\geql \gz\in \langle \mbb{S}\rangle$,
$\delta(\alpha-1)^r\geql \gz\in \mbb{S}$;
there exists a contradiction of $\mbb{S}$, which is a contradiction that there does not exist a contradiction of $\mbb{S}$.

Case 2.2.1.2:
There exists $a^*\in \mi{atoms}(\varepsilon)\cup \mi{qatoms}(\varepsilon)$ such that $a^*\geql \gz\in \mbb{S}$.
Then $\gz\gle \delta(\alpha-1)\in \mbb{S}$,
$\varepsilon\not\in \{\gz,\gu\}$,
$\varepsilon\in \mi{GConj}_{\mc A}^{{\mc L}\cup \tilde{\mbb{W}}^*}$,
$\delta(\alpha-1)^r\geql \varepsilon\in \langle \mbb{S}\rangle$,
$\delta(\alpha-1)^r\geql \varepsilon\in \mbb{S}$;
there exists a contradiction of $\mbb{S}$, which is a contradiction that there does not exist a contradiction of $\mbb{S}$.

Case 2.2.1.3:
$\varepsilon\neq \gz$, and for all $a\in \mi{atoms}(\varepsilon)\cup \mi{qatoms}(\varepsilon)$, $a\geql \gz\not\in \mbb{S}$.
Then $\delta(\alpha-1)^r\geql \varepsilon\in \langle \mbb{S}\rangle-\mi{clo}$,
$\varepsilon\in \{\gu\}\cup \mi{GConj}_{{\mc A}^\gu}^{{\mc L}\cup \tilde{\mbb{W}}^*}=\{\gu\}\cup \mi{GConj}_{\mc A}^{{\mc L}\cup \tilde{\mbb{W}}^*}$,
${\mc A}^\gu=\mi{atoms}(\mbb{S})\cup \{\gu\}\cup (\mi{tcons}(\mbb{S})\cap \overline{C}_{\mc L})\cup \mi{qatoms}(\mbb{S})\subseteq
             \mi{GAtom}_{{\mc L}\cup \tilde{\mbb{W}}^*}\cup \{\gu\}\cup \overline{C}_{\mc L}\cup \mi{GQAtom}_{{\mc L}\cup \tilde{\mbb{W}}^*}$,
$\delta(\alpha-1)^r\geql \varepsilon\in \mi{GOrdLit}_{{\mc A}^\gu}^{{\mc L}\cup \tilde{\mbb{W}}^*}\subseteq
                                        \mi{GOrdLit}_{\mi{GAtom}_{{\mc L}\cup \tilde{\mbb{W}}^*}\cup \{\gu\}\cup \overline{C}_{\mc L}\cup \mi{GQAtom}_{{\mc L}\cup \tilde{\mbb{W}}^*}}^{{\mc L}\cup \tilde{\mbb{W}}^*}$,
$\delta(\alpha-1)\in \mi{atoms}(\mbb{S})\cup \mi{qatoms}(\mbb{S})$,
$\delta(\alpha-1)\not\in \mi{dom}({\mc V}_{\alpha-1})\supseteq \mi{atoms}(\varepsilon)\cup \mi{qatoms}(\varepsilon)$,
$\delta(\alpha-1)^r\neq \varepsilon$;
$\delta(\alpha-1)^r\geql \varepsilon$ is not a contradiction or a tautology;
$\gz\gle \delta(\alpha-1)\in \mbb{S}$,
$\mi{atoms}(\varepsilon)\cup \mi{tcons}(\varepsilon)\cup \mi{qatoms}(\varepsilon)\subseteq {\mc A}^\gu=\mi{atoms}(\mbb{S})\cup \{\gu\}\cup (\mi{tcons}(\mbb{S})\cap \overline{C}_{\mc L})\cup \mi{qatoms}(\mbb{S})$;
for all $a\in \mi{atoms}(\varepsilon)\cup \mi{qatoms}(\varepsilon)\subseteq \mi{atoms}(\mbb{S})\cup \mi{qatoms}(\mbb{S})$, $\gz\gle a\underset{\text{(\ref{eq8az})}}{\in} \mbb{S}$;
$\{\delta(\alpha-1)^r\geql \varepsilon\}\subseteq \mbb{S}$ is guarded with respect to $\mbb{S}$;
$\delta(\alpha-1)^r\geql \varepsilon=\mi{reduced}(\delta(\alpha-1)^r\geql \varepsilon)\in \mi{clo}$, which is a contradiction with $\delta(\alpha-1)^r\geql \varepsilon\not\in \mi{clo}$.

Case 2.2.2:
$l=\delta(\alpha-1)^r\geql \varepsilon\in \mi{clo}$.
Then there exist $\{l_0,\dots,l_n\}\subseteq \mbb{S}$ being guarded with respect to $\mbb{S}$,
$\langle l_0\rangle,\dots,\langle l_n\rangle\in \langle \mbb{S}\rangle$, $r_0,\dots,r_n\in \mbb{Q}^+$ satisfying
$l=\delta(\alpha-1)^r\geql \varepsilon=\mi{reduced}(\bigmult_{i=0}^n \langle l_i\rangle^{r_i})\in \mi{clo}\subseteq \mi{GLit}_{{\mc A}^\gu}^{{\mc L}\cup \tilde{\mbb{W}}^*}$;
$\mi{atoms}(\varepsilon)\cup \mi{qatoms}(\varepsilon)\subseteq 
 \mi{atoms}(\mi{reduced}(\bigmult_{i=0}^n \langle l_i\rangle^{r_i}))\cup \mi{qatoms}(\mi{reduced}(\bigmult_{i=0}^n \langle l_i\rangle^{r_i}))\underset{\text{(\ref{eq7g})}}{\subseteq}
 \mi{atoms}(\bigmult_{i=0}^n \langle l_i\rangle^{r_i})\cup \mi{qatoms}(\bigmult_{i=0}^n \langle l_i\rangle^{r_i})=
 \mi{atoms}(l_0,\dots,l_n)\cup \mi{qatoms}(l_0,\dots,l_n)$,
$\{\gz\gle a \,|\, a\in \mi{atoms}(\varepsilon)\cup \mi{qatoms}(\varepsilon)\}\subseteq \{\gz\gle a \,|\, a\in \mi{atoms}(l_0,\dots,l_n)\cup \mi{qatoms}(l_0,\dots,l_n)\}\subseteq \mbb{S}$,
$\varepsilon\in \{\gu\}\cup \mi{GConj}_{{\mc A}^\gu}^{{\mc L}\cup \tilde{\mbb{W}}^*}$,
$\mi{atoms}(\varepsilon)\cup \mi{tcons}(\varepsilon)\cup \mi{qatoms}(\varepsilon)\subseteq {\mc A}^\gu=\mi{atoms}(\mbb{S})\cup \{\gu\}\cup (\mi{tcons}(\mbb{S})\cap \overline{C}_{\mc L})\cup \mi{qatoms}(\mbb{S})$;
for all $c\in \mi{tcons}(\varepsilon)\subseteq \{\gu\}\cup (\mi{tcons}(\mbb{S})\cap \overline{C}_{\mc L})\subseteq \mi{dom}({\mc V}_{\alpha-1})$,
either $c=\gu$, ${\mc V}_{\alpha-1}(c)={\mc V}_{\alpha-1}(\gu)=1$,
or $c\in \mi{tcons}(\mbb{S})\cap \overline{C}_{\mc L}$, ${\mc V}_{\alpha-1}(c)=\underline{c}\in C_{\mc L}\subseteq (0,1)$;
${\mc V}_{\alpha-1}(c)\in (0,1]$;
for all $a\in \mi{atoms}(\varepsilon)\cup \mi{qatoms}(\varepsilon)\subseteq \mi{dom}({\mc V}_{\alpha-1})$,
$\gz\gle a\in \mbb{S}$, 
$\gz\gle a\in \langle \mbb{S}\rangle$,
$\mi{dom}({\mc V}_{\alpha-1})=\mi{tcons}(\mbb{S})\cup \delta[\alpha-1]$,
$a\in \delta[\alpha-1]$;
by the induction hypothesis for $\alpha-1$, ${\mc V}_{\alpha-1}(a)\underset{\text{(g)}}{\in} (0,1]$;
$\|\varepsilon\|^{{\mc V}_{\alpha-1}}\in (0,1]$;
$(\delta(\alpha-1)^r\geql \varepsilon)^{\frac{1}{r}}=\delta(\alpha-1)^{\frac{r}{r}}\geql \varepsilon^{\frac{1}{r}}=\delta(\alpha-1)\geql \varepsilon^{\frac{1}{r}}\underset{\text{(\ref{eq8d})}}{\in} \mi{clo}$,
$\delta(\alpha-1)^{r^*}\geql \varepsilon^*\in \mi{clo}$,
$\varepsilon^*\geql \delta(\alpha-1)^{r^*}\underset{\text{(\ref{eq8b})}}{\in} \mi{clo}$,
$(\varepsilon^*\geql \delta(\alpha-1)^{r^*})^{\frac{1}{r^*}}=(\varepsilon^*)^{\frac{1}{r^*}}\geql \delta(\alpha-1)^{\frac{r^*}{r^*}}=(\varepsilon^*)^{\frac{1}{r^*}}\geql \delta(\alpha-1)\underset{\text{(\ref{eq8d})}}{\in} \mi{clo}$,
\begin{alignat*}{1}
& \mi{reduced}((\delta(\alpha-1)\geql \varepsilon^{\frac{1}{r}})\mult ((\varepsilon^*)^{\frac{1}{r^*}}\geql \delta(\alpha-1)))= \\
& \mi{reduced}(((\varepsilon^*)^{\frac{1}{r^*}}\mult \delta(\alpha-1))\geql (\varepsilon^{\frac{1}{r}}\mult \delta(\alpha-1)))\overset{\text{(\ref{eq7h})}}{=\!\!=} \\
& \mi{reduced}((\varepsilon^*)^{\frac{1}{r^*}}\geql \varepsilon^{\frac{1}{r}})= 
  \mi{reduced}^-((\varepsilon^*)^{\frac{1}{r^*}}\geql \varepsilon^{\frac{1}{r}})\geql 
  \mi{reduced}^+((\varepsilon^*)^{\frac{1}{r^*}}\geql \varepsilon^{\frac{1}{r}})\underset{\text{(\ref{eq8c})}}{\in} \mi{clo},
\end{alignat*}
$\mi{atoms}(\mi{reduced}^-((\varepsilon^*)^{\frac{1}{r^*}}\geql \varepsilon^{\frac{1}{r}}))\cup \mi{qatoms}(\mi{reduced}^-((\varepsilon^*)^{\frac{1}{r^*}}\geql \varepsilon^{\frac{1}{r}}))\underset{\text{(\ref{eq7a})}}{\subseteq}
 \mi{atoms}((\varepsilon^*)^{\frac{1}{r^*}})\cup \mi{qatoms}((\varepsilon^*)^{\frac{1}{r^*}})=\mi{atoms}(\varepsilon^*)\cup \mi{qatoms}(\varepsilon^*)\subseteq \mi{dom}({\mc V}_{\alpha-1})$,
$\mi{atoms}(\mi{reduced}^+((\varepsilon^*)^{\frac{1}{r^*}}\geql \varepsilon^{\frac{1}{r}}))\cup \mi{qatoms}(\mi{reduced}^+((\varepsilon^*)^{\frac{1}{r^*}}\geql \varepsilon^{\frac{1}{r}}))\underset{\text{(\ref{eq7b})}}{\subseteq}
 \mi{atoms}(\varepsilon^{\frac{1}{r}})\cup \mi{qatoms}(\varepsilon^{\frac{1}{r}})=\mi{atoms}(\varepsilon)\cup \mi{qatoms}(\varepsilon)\subseteq \mi{dom}({\mc V}_{\alpha-1})$;
by the induction hypothesis for $\alpha-1$, 
$\|\mi{reduced}^-((\varepsilon^*)^{\frac{1}{r^*}}\geql \varepsilon^{\frac{1}{r}})\|^{{\mc V}_{\alpha-1}}\overset{\text{(c)}}{=\!\!=}
 \|\mi{reduced}^+((\varepsilon^*)^{\frac{1}{r^*}}\geql \varepsilon^{\frac{1}{r}})\|^{{\mc V}_{\alpha-1}}$;
\begin{alignat*}{1}
& \|(\varepsilon^*)^{\frac{1}{r^*}}\|^{{\mc V}_{\alpha-1}}=\left(\|\varepsilon^*\|^{{\mc V}_{\alpha-1}}\right)^{\frac{1}{r^*}}\overset{\text{(\ref{eq7ii})}}{=\!\!=} 
  \|\varepsilon^{\frac{1}{r}}\|^{{\mc V}_{\alpha-1}}=\left(\|\varepsilon\|^{{\mc V}_{\alpha-1}}\right)^{\frac{1}{r}}, \\
& c=\left(\|\varepsilon\|^{{\mc V}_{\alpha-1}}\right)^{\frac{1}{r}}=\left(\|\varepsilon^*\|^{{\mc V}_{\alpha-1}}\right)^{\frac{1}{r^*}}\in (0,1].
\end{alignat*}

So, in both Cases 2.2.1 and 2.2.2, 
$\mbb{E}_{\alpha-1}=\left\{\left(\|\varepsilon^*\|^{{\mc V}_{\alpha-1}}\right)^{\frac{1}{r^*}}\right\}$ is a singleton;
(a) holds.

\begin{equation*}
\sigma_{\alpha-1}=\bigfvee \mbb{E}_{\alpha-1}=\bigfvee \left\{\left(\|\varepsilon^*\|^{{\mc V}_{\alpha-1}}\right)^{\frac{1}{r^*}}\right\}=
                  \left(\|\varepsilon^*\|^{{\mc V}_{\alpha-1}}\right)^{\frac{1}{r^*}}\in (0,1];
\end{equation*}
(b) holds.

Thus, in both Cases 2.1 and 2.2,
$\mbb{E}_{\alpha-1}=\left\{\left(\|\varepsilon^*\|^{{\mc V}_{\alpha-1}}\right)^{\frac{1}{r^*}}\right\}$ is a singleton;
(a) holds.

\begin{equation*}
\sigma_{\alpha-1}=\bigfvee \mbb{E}_{\alpha-1}=\bigfvee \left\{\left(\|\varepsilon^*\|^{{\mc V}_{\alpha-1}}\right)^{\frac{1}{r^*}}\right\}=
                  \left(\|\varepsilon^*\|^{{\mc V}_{\alpha-1}}\right)^{\frac{1}{r^*}}\in [0,1];
\end{equation*}
(\ref{eq8g}) holds.
\qed
\end{proof}

\subsection{Full proof of the statement (\ref{eq8jj}) of Theorem \ref{T3}} 
\label{S7.10}

\begin{proof}   
Let $d\in \mbb{DE}_{\alpha-1}$.
Then there exist $\varepsilon\in \{\gu\}\cup \mi{GConj}_{\mc A}^{{\mc L}\cup \tilde{\mbb{W}}^*}$,
$\mi{atoms}(\varepsilon)\cup \mi{qatoms}(\varepsilon)\subseteq \mi{dom}({\mc V}_{\alpha-1})$, and $r\in \mbb{Q}^+$ satisfying
$\varepsilon\gleq \delta(\alpha-1)^r\in \mi{clo}$ and $d=\left(\|\varepsilon\|^{{\mc V}_{\alpha-1}}\right)^{\frac{1}{r}}$;
there exist $\{l_0,\dots,l_n\}\subseteq \mbb{S}$ being guarded with respect to $\mbb{S}$,
$\langle l_0\rangle,\dots,\langle l_n\rangle\in \langle \mbb{S}\rangle$, $r_0,\dots,r_n\in \mbb{Q}^+$ satisfying
$\varepsilon\gleq \delta(\alpha-1)^r=\mi{reduced}(\bigmult_{i=0}^n \langle l_i\rangle^{r_i})\in \mi{clo}\subseteq \mi{GLit}_{{\mc A}^\gu}^{{\mc L}\cup \tilde{\mbb{W}}^*}$;
$\mi{atoms}(\varepsilon)\cup \mi{qatoms}(\varepsilon)\subseteq 
 \mi{atoms}(\mi{reduced}(\bigmult_{i=0}^n \langle l_i\rangle^{r_i}))\cup \mi{qatoms}(\mi{reduced}(\bigmult_{i=0}^n \langle l_i\rangle^{r_i}))\underset{\text{(\ref{eq7g})}}{\subseteq}
 \mi{atoms}(\bigmult_{i=0}^n \langle l_i\rangle^{r_i})\cup \mi{qatoms}(\bigmult_{i=0}^n \langle l_i\rangle^{r_i})=
 \mi{atoms}(l_0,\dots,l_n)\cup \mi{qatoms}(l_0,\dots,l_n)$,
$\{\gz\gle a \,|\, a\in \mi{atoms}(\varepsilon)\cup \mi{qatoms}(\varepsilon)\}\subseteq \{\gz\gle a \,|\, a\in \mi{atoms}(l_0,\dots,l_n)\cup \mi{qatoms}(l_0,\dots,l_n)\}\subseteq \mbb{S}$,
$\varepsilon\in \{\gu\}\cup \mi{GConj}_{{\mc A}^\gu}^{{\mc L}\cup \tilde{\mbb{W}}^*}$,
$\mi{atoms}(\varepsilon)\cup \mi{tcons}(\varepsilon)\cup \mi{qatoms}(\varepsilon)\subseteq {\mc A}^\gu=\mi{atoms}(\mbb{S})\cup \{\gu\}\cup (\mi{tcons}(\mbb{S})\cap \overline{C}_{\mc L})\cup \mi{qatoms}(\mbb{S})$;
for all $c\in \mi{tcons}(\varepsilon)\subseteq \{\gu\}\cup (\mi{tcons}(\mbb{S})\cap \overline{C}_{\mc L})\subseteq \mi{dom}({\mc V}_{\alpha-1})$,
either $c=\gu$, ${\mc V}_{\alpha-1}(c)={\mc V}_{\alpha-1}(\gu)=1$,
or $c\in \mi{tcons}(\mbb{S})\cap \overline{C}_{\mc L}$, ${\mc V}_{\alpha-1}(c)=\underline{c}\in C_{\mc L}\subseteq (0,1)$;
${\mc V}_{\alpha-1}(c)\in (0,1]$;
for all $a\in \mi{atoms}(\varepsilon)\cup \mi{qatoms}(\varepsilon)\subseteq \mi{dom}({\mc V}_{\alpha-1})$,
$\gz\gle a\in \mbb{S}$, 
$\gz\gle a\in \langle \mbb{S}\rangle$,
$\mi{dom}({\mc V}_{\alpha-1})=\mi{tcons}(\mbb{S})\cup \delta[\alpha-1]$,
$a\in \delta[\alpha-1]$;
by the induction hypothesis for $\alpha-1$, ${\mc V}_{\alpha-1}(a)\underset{\text{(g)}}{\in} (0,1]$;
$\|\varepsilon\|^{{\mc V}_{\alpha-1}}\in (0,1]$,
$d=\left(\|\varepsilon\|^{{\mc V}_{\alpha-1}}\right)^{\frac{1}{r}}\in (0,1]$;
$\mbb{DE}_{\alpha-1}\subseteq (0,1]$.

Let $d\in \mbb{UE}_{\alpha-1}$.
Then there exist $\varepsilon\in \mi{GConj}_{\mc A}^{{\mc L}\cup \tilde{\mbb{W}}^*}$,
$\mi{atoms}(\varepsilon)\cup \mi{qatoms}(\varepsilon)\subseteq \mi{dom}({\mc V}_{\alpha-1})$, and $r\in \mbb{Q}^+$ satisfying
$\delta(\alpha-1)^r\gleq \varepsilon\in \mi{clo}$ and $d=\left(\|\varepsilon\|^{{\mc V}_{\alpha-1}}\right)^{\frac{1}{r}}$;
there exist $\{l_0,\dots,l_n\}\subseteq \mbb{S}$ being guarded with respect to $\mbb{S}$,
$\langle l_0\rangle,\dots,\langle l_n\rangle\in \langle \mbb{S}\rangle$, $r_0,\dots,r_n\in \mbb{Q}^+$ satisfying
$\delta(\alpha-1)^r\gle \varepsilon=\mi{reduced}(\bigmult_{i=0}^n \langle l_i\rangle^{r_i})\in \mi{clo}\subseteq \mi{GLit}_{{\mc A}^\gu}^{{\mc L}\cup \tilde{\mbb{W}}^*}$;
$\mi{atoms}(\varepsilon)\cup \mi{qatoms}(\varepsilon)\subseteq 
 \mi{atoms}(\mi{reduced}(\bigmult_{i=0}^n \langle l_i\rangle^{r_i}))\cup \mi{qatoms}(\mi{reduced}(\bigmult_{i=0}^n \langle l_i\rangle^{r_i}))\underset{\text{(\ref{eq7g})}}{\subseteq}
 \mi{atoms}(\bigmult_{i=0}^n \langle l_i\rangle^{r_i})\cup \mi{qatoms}(\bigmult_{i=0}^n \langle l_i\rangle^{r_i})=
 \mi{atoms}(l_0,\dots,l_n)\cup \mi{qatoms}(l_0,\dots,l_n)$,
$\{\gz\gle a \,|\, a\in \mi{atoms}(\varepsilon)\cup \mi{qatoms}(\varepsilon)\}\subseteq \{\gz\gle a \,|\, a\in \mi{atoms}(l_0,\dots,l_n)\cup \mi{qatoms}(l_0,\dots,l_n)\}\subseteq \mbb{S}$,
$\varepsilon\in \{\gu\}\cup \mi{GConj}_{{\mc A}^\gu}^{{\mc L}\cup \tilde{\mbb{W}}^*}$,
$\mi{atoms}(\varepsilon)\cup \mi{tcons}(\varepsilon)\cup \mi{qatoms}(\varepsilon)\subseteq {\mc A}^\gu=\mi{atoms}(\mbb{S})\cup \{\gu\}\cup (\mi{tcons}(\mbb{S})\cap \overline{C}_{\mc L})\cup \mi{qatoms}(\mbb{S})$;
for all $c\in \mi{tcons}(\varepsilon)\subseteq \mi{tcons}(\mbb{S})\cap \overline{C}_{\mc L}\subseteq \mi{dom}({\mc V}_{\alpha-1})$,
$c\in \mi{tcons}(\mbb{S})\cap \overline{C}_{\mc L}$, ${\mc V}_{\alpha-1}(c)=\underline{c}\in C_{\mc L}\subseteq (0,1)$;
for all $a\in \mi{atoms}(\varepsilon)\cup \mi{qatoms}(\varepsilon)\subseteq \mi{dom}({\mc V}_{\alpha-1})$,
$\gz\gle a\in \mbb{S}$, 
$\gz\gle a\in \langle \mbb{S}\rangle$, 
$\mi{dom}({\mc V}_{\alpha-1})=\mi{tcons}(\mbb{S})\cup \delta[\alpha-1]$,
$a\in \delta[\alpha-1]$;
by the induction hypothesis for $\alpha-1$, ${\mc V}_{\alpha-1}(a)\underset{\text{(g)}}{\in} (0,1]$;
$\|\varepsilon\|^{{\mc V}_{\alpha-1}}\in (0,1]$,
$d=\left(\|\varepsilon\|^{{\mc V}_{\alpha-1}}\right)^{\frac{1}{r}}\in (0,1]$;
$\mbb{UE}_{\alpha-1}\subseteq (0,1]$.

Let $d\in \mbb{U}_{\alpha-1}$.
Then there exist $\varepsilon\in \{\gu\}\cup \mi{GConj}_{\mc A}^{{\mc L}\cup \tilde{\mbb{W}}^*}$,
$\mi{atoms}(\varepsilon)\cup \mi{qatoms}(\varepsilon)\subseteq \mi{dom}({\mc V}_{\alpha-1})$, and $r\in \mbb{Q}^+$ satisfying
$\delta(\alpha-1)^r\gle \varepsilon\in \mi{clo}$ and $d=\left(\|\varepsilon\|^{{\mc V}_{\alpha-1}}\right)^{\frac{1}{r}}$;
there exist $\{l_0,\dots,l_n\}\subseteq \mbb{S}$ being guarded with respect to $\mbb{S}$,
$\langle l_0\rangle,\dots,\langle l_n\rangle\in \langle \mbb{S}\rangle$, $r_0,\dots,r_n\in \mbb{Q}^+$ satisfying
$\delta(\alpha-1)^r\gle \varepsilon=\mi{reduced}(\bigmult_{i=0}^n \langle l_i\rangle^{r_i})\in \mi{clo}\subseteq \mi{GLit}_{{\mc A}^\gu}^{{\mc L}\cup \tilde{\mbb{W}}^*}$;
$\mi{atoms}(\varepsilon)\cup \mi{qatoms}(\varepsilon)\subseteq 
 \mi{atoms}(\mi{reduced}(\bigmult_{i=0}^n \langle l_i\rangle^{r_i}))\cup \mi{qatoms}(\mi{reduced}(\bigmult_{i=0}^n \langle l_i\rangle^{r_i}))\underset{\text{(\ref{eq7g})}}{\subseteq}
 \mi{atoms}(\bigmult_{i=0}^n \langle l_i\rangle^{r_i})\cup \mi{qatoms}(\bigmult_{i=0}^n \langle l_i\rangle^{r_i})=
 \mi{atoms}(l_0,\dots,l_n)\cup \mi{qatoms}(l_0,\dots,l_n)$,
$\{\gz\gle a \,|\, a\in \mi{atoms}(\varepsilon)\cup \mi{qatoms}(\varepsilon)\}\subseteq \{\gz\gle a \,|\, a\in \mi{atoms}(l_0,\dots,l_n)\cup \mi{qatoms}(l_0,\dots,l_n)\}\subseteq \mbb{S}$,
$\varepsilon\in \{\gu\}\cup \mi{GConj}_{{\mc A}^\gu}^{{\mc L}\cup \tilde{\mbb{W}}^*}$,
$\mi{atoms}(\varepsilon)\cup \mi{tcons}(\varepsilon)\cup \mi{qatoms}(\varepsilon)\subseteq {\mc A}^\gu=\mi{atoms}(\mbb{S})\cup \{\gu\}\cup (\mi{tcons}(\mbb{S})\cap \overline{C}_{\mc L})\cup \mi{qatoms}(\mbb{S})$;
for all $c\in \mi{tcons}(\varepsilon)\subseteq \{\gu\}\cup (\mi{tcons}(\mbb{S})\cap \overline{C}_{\mc L})\subseteq \mi{dom}({\mc V}_{\alpha-1})$,
either $c=\gu$, ${\mc V}_{\alpha-1}(c)={\mc V}_{\alpha-1}(\gu)=1$,
or $c\in \mi{tcons}(\mbb{S})\cap \overline{C}_{\mc L}$, ${\mc V}_{\alpha-1}(c)=\underline{c}\in C_{\mc L}\subseteq (0,1)$;
${\mc V}_{\alpha-1}(c)\in (0,1]$;
for all $a\in \mi{atoms}(\varepsilon)\cup \mi{qatoms}(\varepsilon)\subseteq \mi{dom}({\mc V}_{\alpha-1})$,
$\gz\gle a\in \mbb{S}$, 
$\gz\gle a\in \langle \mbb{S}\rangle$,
$\mi{dom}({\mc V}_{\alpha-1})=\mi{tcons}(\mbb{S})\cup \delta[\alpha-1]$,
$a\in \delta[\alpha-1]$;
by the induction hypothesis for $\alpha-1$, ${\mc V}_{\alpha-1}(a)\underset{\text{(g)}}{\in} (0,1]$;
$\|\varepsilon\|^{{\mc V}_{\alpha-1}}\in (0,1]$,
$d=\left(\|\varepsilon\|^{{\mc V}_{\alpha-1}}\right)^{\frac{1}{r}}\in (0,1]$;
$\mbb{U}_{\alpha-1}\subseteq (0,1]$;
(a) holds.

Let $d\in \mbb{D}_{\alpha-1}$.
Then there exist $\varepsilon\in \{\gz\}\cup \mi{GConj}_{\mc A}^{{\mc L}\cup \tilde{\mbb{W}}^*}$,
$\mi{atoms}(\varepsilon)\cup \mi{qatoms}(\varepsilon)\subseteq \mi{dom}({\mc V}_{\alpha-1})$, and $r\in \mbb{Q}^+$ satisfying
$\varepsilon\gle \delta(\alpha-1)^r\in \langle \mbb{S}\rangle\cup \mi{clo}$ and $d=\left(\|\varepsilon\|^{{\mc V}_{\alpha-1}}\right)^{\frac{1}{r}}$;
$\delta(\alpha-1)\in \mi{atoms}(\mbb{S})\cup \mi{qatoms}(\mbb{S})$,
$\delta(\alpha-1), \delta(\alpha-1)^r\in \mi{GConj}_{{\mc A}^\gu}^{{\mc L}\cup \tilde{\mbb{W}}^*}=\mi{GConj}_{\mc A}^{{\mc L}\cup \tilde{\mbb{W}}^*}$.
We get two cases for $\varepsilon\gle \delta(\alpha-1)^r\in \langle \mbb{S}\rangle\cup \mi{clo}$.

Case 2.3:
$\varepsilon\gle \delta(\alpha-1)^r\in \langle \mbb{S}\rangle-\mi{clo}$.
Then $\delta(\alpha-1)\in \mi{atoms}(\mbb{S})\cup \mi{qatoms}(\mbb{S})$, and
by (\ref{eq8az}) for $\delta(\alpha-1)$, either $\delta(\alpha-1)\geql \gz\in \mbb{S}$ or $\gz\gle \delta(\alpha-1)\in \mbb{S}$.
We get two cases for $\delta(\alpha-1)$.

Case 2.3.1:
$\delta(\alpha-1)\geql \gz\in \mbb{S}$.
Then $\varepsilon\gle \delta(\alpha-1)^r\in \langle \mbb{S}\rangle$,
$\varepsilon\gle \delta(\alpha-1)^r\in \mbb{S}$;
there exists a contradiction of $\mbb{S}$, which is a contradiction that there does not exist a contradiction of $\mbb{S}$.

Case 2.3.2:
$\gz\gle \delta(\alpha-1)\in \mbb{S}$.
We get two cases for $\varepsilon$.

Case 2.3.2.1:
Either $\varepsilon=\gz$ or there exists $a^*\in \mi{atoms}(\varepsilon)\cup \mi{qatoms}(\varepsilon)$ such that $a^*\geql \gz\in \mbb{S}$.
Then either $\left(\|\varepsilon\|^{{\mc V}_{\alpha-1}}\right)^{\frac{1}{r}}=\left(\|\gz\|^{{\mc V}_{\alpha-1}}\right)^{\frac{1}{r}}=0$;
or $a^*\in \mi{atoms}(\varepsilon)\cup \mi{qatoms}(\varepsilon)\subseteq \mi{dom}({\mc V}_{\alpha-1})$,
$a^*\geql \gz\in \langle \mbb{S}\rangle$,
$\mi{dom}({\mc V}_{\alpha-1})=\mi{tcons}(\mbb{S})\cup \delta[\alpha-1]$,
$a^*\in \delta[\alpha-1]$;
by the induction hypothesis for $\alpha-1$, ${\mc V}_{\alpha-1}(a^*)\overset{\text{(f)}}{=\!\!=} 0$;
$\|\varepsilon\|^{{\mc V}_{\alpha-1}}=0$,
$\left(\|\varepsilon\|^{{\mc V}_{\alpha-1}}\right)^{\frac{1}{r}}=0$;
$d=\left(\|\varepsilon\|^{{\mc V}_{\alpha-1}}\right)^{\frac{1}{r}}=0\in [0,1)$.

Case 2.3.2.2:
$\varepsilon\neq \gz$, and for all $a\in \mi{atoms}(\varepsilon)\cup \mi{qatoms}(\varepsilon)$, $a\geql \gz\not\in \mbb{S}$.
Then $\varepsilon\gle \delta(\alpha-1)^r\in \langle \mbb{S}\rangle-\mi{clo}$,
$\varepsilon\in \{\gz\}\cup \mi{GConj}_{\mc A}^{{\mc L}\cup \tilde{\mbb{W}}^*}$,
$\varepsilon\in \mi{GConj}_{{\mc A}^\gu}^{{\mc L}\cup \tilde{\mbb{W}}^*}=\mi{GConj}_{\mc A}^{{\mc L}\cup \tilde{\mbb{W}}^*}$,
${\mc A}^\gu=\mi{atoms}(\mbb{S})\cup \{\gu\}\cup (\mi{tcons}(\mbb{S})\cap \overline{C}_{\mc L})\cup \mi{qatoms}(\mbb{S})\subseteq
             \mi{GAtom}_{{\mc L}\cup \tilde{\mbb{W}}^*}\cup \{\gu\}\cup \overline{C}_{\mc L}\cup \mi{GQAtom}_{{\mc L}\cup \tilde{\mbb{W}}^*}$,
$\varepsilon\gle \delta(\alpha-1)^r\in \mi{GOrdLit}_{{\mc A}^\gu}^{{\mc L}\cup \tilde{\mbb{W}}^*}\subseteq
                                       \mi{GOrdLit}_{\mi{GAtom}_{{\mc L}\cup \tilde{\mbb{W}}^*}\cup \{\gu\}\cup \overline{C}_{\mc L}\cup \mi{GQAtom}_{{\mc L}\cup \tilde{\mbb{W}}^*}}^{{\mc L}\cup \tilde{\mbb{W}}^*}$,
$\delta(\alpha-1)\in \mi{atoms}(\mbb{S})\cup \mi{qatoms}(\mbb{S})$,
$\delta(\alpha-1)\not\in \mi{dom}({\mc V}_{\alpha-1})\supseteq \mi{atoms}(\varepsilon)\cup \mi{qatoms}(\varepsilon)$,
$\delta(\alpha-1)^r\neq \gz$,
$\varepsilon\neq \gu$,
$\varepsilon\not\sqsubseteq \delta(\alpha-1)^r$;
$\varepsilon\gle \delta(\alpha-1)^r$ is not a contradiction; 
$\delta(\alpha-1)^r\neq \gu$;
$\varepsilon\gle \delta(\alpha-1)^r$ is not a tautology;
$\mi{atoms}(\varepsilon)\cup \mi{tcons}(\varepsilon)\cup \mi{qatoms}(\varepsilon)\subseteq {\mc A}^\gu=\mi{atoms}(\mbb{S})\cup \{\gu\}\cup (\mi{tcons}(\mbb{S})\cap \overline{C}_{\mc L})\cup \mi{qatoms}(\mbb{S})$;
for all $a\in \mi{atoms}(\varepsilon)\cup \mi{qatoms}(\varepsilon)\subseteq \mi{atoms}(\mbb{S})\cup \mi{qatoms}(\mbb{S})$, $\gz\gle a\underset{\text{(\ref{eq8az})}}{\in} \mbb{S}$;
$\gz\gle \delta(\alpha-1)\in \mbb{S}$;
$\{\varepsilon\gle \delta(\alpha-1)^r\}\subseteq \mbb{S}$ is guarded with respect to $\mbb{S}$;
$\varepsilon\gle \delta(\alpha-1)^r=\mi{reduced}(\varepsilon\gle \delta(\alpha-1)^r)\in \mi{clo}$, which is a contradiction with $\varepsilon\gle \delta(\alpha-1)^r\not\in \mi{clo}$.

Case 2.4:
$\varepsilon\gle \delta(\alpha-1)^r\in \mi{clo}$.
Then there exist $\{l_0,\dots,l_n\}\subseteq \mbb{S}$ being guarded with respect to $\mbb{S}$,
$\langle l_0\rangle,\dots,\langle l_n\rangle\in \langle \mbb{S}\rangle$, $r_0,\dots,r_n\in \mbb{Q}^+$ satisfying
$\varepsilon\gle \delta(\alpha-1)^r=\mi{reduced}(\bigmult_{i=0}^n \langle l_i\rangle^{r_i})\in \mi{clo}\subseteq \mi{GLit}_{{\mc A}^\gu}^{{\mc L}\cup \tilde{\mbb{W}}^*}$;
$\delta(\alpha-1)\in \mi{atoms}(\mbb{S})\cup \mi{qatoms}(\mbb{S})$,
$\mi{atoms}(\varepsilon)\cup \mi{qatoms}(\varepsilon)\cup \mi{atoms}(\delta(\alpha-1))\cup \mi{qatoms}(\delta(\alpha-1))\subseteq 
 \mi{atoms}(\mi{reduced}(\bigmult_{i=0}^n \langle l_i\rangle^{r_i}))\cup \mi{qatoms}(\mi{reduced}(\bigmult_{i=0}^n \langle l_i\rangle^{r_i}))\underset{\text{(\ref{eq7g})}}{\subseteq}
 \mi{atoms}(\bigmult_{i=0}^n \langle l_i\rangle^{r_i})\cup \mi{qatoms}(\bigmult_{i=0}^n \langle l_i\rangle^{r_i})=
 \mi{atoms}(l_0,\dots,l_n)\cup \mi{qatoms}(l_0,\dots,l_n)$,
$\{\gz\gle a \,|\, a\in \mi{atoms}(\varepsilon)\cup \mi{qatoms}(\varepsilon)\cup \mi{atoms}(\delta(\alpha-1))\cup \mi{qatoms}(\delta(\alpha-1))\}\subseteq 
 \{\gz\gle a \,|\, a\in \mi{atoms}(l_0,\dots,l_n)\cup \mi{qatoms}(l_0,\dots,l_n)\}\subseteq \mbb{S}$,
$\gz\gle \delta(\alpha-1)\in \mbb{S}$,
$\varepsilon\in \{\gu\}\cup \mi{GConj}_{{\mc A}^\gu}^{{\mc L}\cup \tilde{\mbb{W}}^*}$,
$\mi{atoms}(\varepsilon)\cup \mi{tcons}(\varepsilon)\cup \mi{qatoms}(\varepsilon)\subseteq {\mc A}^\gu=\mi{atoms}(\mbb{S})\cup \{\gu\}\cup (\mi{tcons}(\mbb{S})\cap \overline{C}_{\mc L})\cup \mi{qatoms}(\mbb{S})$;
for all $c\in \mi{tcons}(\varepsilon)\subseteq \{\gu\}\cup (\mi{tcons}(\mbb{S})\cap \overline{C}_{\mc L})\subseteq \mi{dom}({\mc V}_{\alpha-1})$,
either $c=\gu$, ${\mc V}_{\alpha-1}(c)={\mc V}_{\alpha-1}(\gu)=1$,
or $c\in \mi{tcons}(\mbb{S})\cap \overline{C}_{\mc L}$, ${\mc V}_{\alpha-1}(c)=\underline{c}\in C_{\mc L}\subseteq (0,1)$;
${\mc V}_{\alpha-1}(c)\in (0,1]$;
for all $a\in \mi{atoms}(\varepsilon)\cup \mi{qatoms}(\varepsilon)\subseteq \mi{dom}({\mc V}_{\alpha-1})$,
$\gz\gle a\in \mbb{S}$, 
$\gz\gle a\in \langle \mbb{S}\rangle$,
$\mi{dom}({\mc V}_{\alpha-1})=\mi{tcons}(\mbb{S})\cup \delta[\alpha-1]$,
$a\in \delta[\alpha-1]$;
by the induction hypothesis for $\alpha-1$, ${\mc V}_{\alpha-1}(a)\underset{\text{(g)}}{\in} (0,1]$;
$\|\varepsilon\|^{{\mc V}_{\alpha-1}}\in (0,1]$;
$\delta(\alpha-1)\gleq \gu\underset{\text{(\ref{eq8aaaaz})}}{\in} \mbb{S}$,
${\mc A}^\gu=\mi{atoms}(\mbb{S})\cup \{\gu\}\cup (\mi{tcons}(\mbb{S})\cap \overline{C}_{\mc L})\cup \mi{qatoms}(\mbb{S})\subseteq
             \mi{GAtom}_{{\mc L}\cup \tilde{\mbb{W}}^*}\cup \{\gu\}\cup \overline{C}_{\mc L}\cup \mi{GQAtom}_{{\mc L}\cup \tilde{\mbb{W}}^*}$,
$\delta(\alpha-1)\gleq \gu\in \mi{GOrdLit}_{{\mc A}^\gu}^{{\mc L}\cup \tilde{\mbb{W}}^*}\subseteq
                              \mi{GOrdLit}_{\mi{GAtom}_{{\mc L}\cup \tilde{\mbb{W}}^*}\cup \{\gu\}\cup \overline{C}_{\mc L}\cup \mi{GQAtom}_{{\mc L}\cup \tilde{\mbb{W}}^*}}^{{\mc L}\cup \tilde{\mbb{W}}^*}$;
$\delta(\alpha-1)\gleq \gu$ is not a contradiction; 
$\delta(\alpha-1)\gleq \gu$ is a tautology of the allowed form; 
$\{\delta(\alpha-1)\gleq \gu\}\subseteq \mbb{S}$ is guarded with respect to $\mbb{S}$;
$\delta(\alpha-1)\gleq \gu\in \langle \mbb{S}\rangle$,
$\delta(\alpha-1)\gleq \gu=\mi{reduced}(\delta(\alpha-1)\gleq \gu)\in \mi{clo}$, 
$(\delta(\alpha-1)\gleq \gu)^r=\delta(\alpha-1)^r\gleq \gu\underset{\text{(\ref{eq8d})}}{\in} \mi{clo}$,
\begin{alignat*}{1}
& \mi{reduced}((\varepsilon\gle \delta(\alpha-1)^r)\mult (\delta(\alpha-1)^r\gleq \gu))= \\
& \mi{reduced}((\varepsilon\mult \delta(\alpha-1)^r)\gle \delta(\alpha-1)^r)\overset{\text{(\ref{eq7h})}}{=\!\!=} \\
& \mi{reduced}(\varepsilon\gle \gu)=\varepsilon\gle \gu\underset{\text{(\ref{eq8c})}}{\in} \mi{clo};
\end{alignat*}
by the induction hypothesis for $\alpha-1$, $\|\varepsilon\|^{{\mc V}_{\alpha-1}}\underset{\text{(e)}}{<} \|\gu\|^{{\mc V}_{\alpha-1}}=1$;
$\|\varepsilon\|^{{\mc V}_{\alpha-1}}\in (0,1)$,
$d=\left(\|\varepsilon\|^{{\mc V}_{\alpha-1}}\right)^{\frac{1}{r}}\in (0,1)$.

So, in both Cases 2.3 and 2.4,
$d=\left(\|\varepsilon\|^{{\mc V}_{\alpha-1}}\right)^{\frac{1}{r}}\in [0,1)$;
$\mbb{D}_{\alpha-1}\subseteq [0,1)$.

Thus, (\ref{eq8jj}) holds.
\qed
\end{proof}

\subsection{Full proof of the statement (\ref{eq8j}) of Theorem \ref{T3}} 
\label{S7.11}

\begin{proof}   
We get that $\mbb{E}_{\alpha-1}=\emptyset$ and
$\sigma_{\alpha-1}=\frac{\mi{max}(\bigfvee \mbb{DE}_{\alpha-1},\bigfvee \mbb{D}_{\alpha-1})+\mi{min}(\bigfwedge \mbb{UE}_{\alpha-1},\bigfwedge \mbb{U}_{\alpha-1})}{2}$.
We distinguish four cases for $\mbb{DE}_{\alpha-1}$, $\mbb{D}_{\alpha-1}$, $\mbb{UE}_{\alpha-1}$, and $\mbb{U}_{\alpha-1}$.

Case 2.5:
$\mbb{DE}_{\alpha-1}=\mbb{D}_{\alpha-1}=\mbb{UE}_{\alpha-1}=\mbb{U}_{\alpha-1}=\emptyset$.
Then 
\begin{alignat*}{1}
\sigma_{\alpha-1} &= \frac{\mi{max}(\bigfvee \mbb{DE}_{\alpha-1},\bigfvee \mbb{D}_{\alpha-1})+\mi{min}(\bigfwedge \mbb{UE}_{\alpha-1},\bigfwedge \mbb{U}_{\alpha-1})}{2}= \\
                  &\phantom{\mbox{}=\mbox{}}
                     \frac{\mi{max}(\bigfvee \emptyset,\bigfvee \emptyset)+\mi{min}(\bigfwedge \emptyset,\bigfwedge \emptyset)}{2}=\frac{1}{2}\in [0,1];
\end{alignat*}
(a) holds.

$\bigfvee \mbb{DE}_{\alpha-1}=\bigfvee \emptyset=0<\sigma_{\alpha-1}=\frac{1}{2}<\bigfwedge \mbb{UE}_{\alpha-1}=\bigfwedge \emptyset=1$;
(b) holds.

$\bigfvee \mbb{D}_{\alpha-1}=\bigfvee \emptyset=0<\sigma_{\alpha-1}=\frac{1}{2}<\bigfwedge \mbb{U}_{\alpha-1}=\bigfwedge \emptyset=1$;
(c) holds.

Case 2.6:
$\mbb{DE}_{\alpha-1}\neq \emptyset$ or $\mbb{D}_{\alpha-1}\neq \emptyset$, and $\mbb{UE}_{\alpha-1}=\mbb{U}_{\alpha-1}=\emptyset$.
Then $\mbb{DE}_{\alpha-1}\underset{\text{(\ref{eq8jj}a)}}{\subseteq} (0,1]$, 
$\mbb{D}_{\alpha-1}\underset{\text{(\ref{eq8jj}b)}}{\subseteq} [0,1)$,
$\bigfvee \mbb{DE}_{\alpha-1}, \bigfvee \mbb{D}_{\alpha-1}\in [0,1]$, 
$\mi{max}(\bigfvee \mbb{DE}_{\alpha-1}^\lambda,\bigfvee \mbb{D}_{\alpha-1}^\lambda)\in [0,1]$,
\begin{alignat*}{1}
\sigma_{\alpha-1} &= \frac{\mi{max}(\bigfvee \mbb{DE}_{\alpha-1},\bigfvee \mbb{D}_{\alpha-1})+\mi{min}(\bigfwedge \mbb{UE}_{\alpha-1},\bigfwedge \mbb{U}_{\alpha-1})}{2}= \\
                  &\phantom{\mbox{}=\mbox{}}
                     \frac{\mi{max}(\bigfvee \mbb{DE}_{\alpha-1},\bigfvee \mbb{D}_{\alpha-1})+\mi{min}(\bigfwedge \emptyset,\bigfwedge \emptyset)}{2}= \\
                  &\phantom{\mbox{}=\mbox{}}
                     \frac{\mi{max}(\bigfvee \mbb{DE}_{\alpha-1},\bigfvee \mbb{D}_{\alpha-1})+1}{2}\in (0,1];
\end{alignat*}
(a) holds.

$0\leq \bigfvee \mbb{DE}_{\alpha-1}\leq 
 \mi{max}(\bigfvee \mbb{DE}_{\alpha-1},\bigfvee \mbb{D}_{\alpha-1})=
 \frac{\mi{max}(\bigfvee \mbb{DE}_{\alpha-1},\bigfvee \mbb{D}_{\alpha-1}^\lambda)+\mi{max}(\bigfvee \mbb{DE}_{\alpha-1},\bigfvee \mbb{D}_{\alpha-1})}{2}\leq 
 \sigma_{\alpha-1}=\linebreak[4]\frac{\mi{max}(\bigfvee \mbb{DE}_{\alpha-1},\bigfvee \mbb{D}_{\alpha-1})+1}{2}\leq 
 \bigfwedge \mbb{UE}_{\alpha-1}=\bigfwedge \emptyset=1$;
(b) holds.

$0\leq \bigfvee \mbb{D}_{\alpha-1}\leq 
 \mi{max}(\bigfvee \mbb{DE}_{\alpha-1},\bigfvee \mbb{D}_{\alpha-1})=
 \frac{\mi{max}(\bigfvee \mbb{DE}_{\alpha-1},\bigfvee \mbb{D}_{\alpha-1}^\lambda)+\mi{max}(\bigfvee \mbb{DE}_{\alpha-1},\bigfvee \mbb{D}_{\alpha-1})}{2}\leq 
 \sigma_{\alpha-1}=\linebreak[4]\frac{\mi{max}(\bigfvee \mbb{DE}_{\alpha-1},\bigfvee \mbb{D}_{\alpha-1})+1}{2}\leq 
 \bigfwedge \mbb{U}_{\alpha-1}=\bigfwedge \emptyset=1$;
(c) holds.

Case 2.7:
$\mbb{DE}_{\alpha-1}=\mbb{D}_{\alpha-1}=\emptyset$, and $\mbb{UE}_{\alpha-1}\neq \emptyset$ or $\mbb{U}_{\alpha-1}\neq \emptyset$.
Then $\mbb{UE}_{\alpha-1}, \mbb{U}_{\alpha-1}\underset{\text{(\ref{eq8jj}a)}}{\subseteq} (0,1]$,
$\bigfwedge \mbb{UE}_{\alpha-1}, \bigfwedge \mbb{U}_{\alpha-1}\in [0,1]$,
$\mi{min}(\bigfwedge \mbb{UE}_{\alpha-1},\bigfwedge \mbb{U}_{\alpha-1})\in [0,1]$,
\begin{alignat*}{1}
\sigma_{\alpha-1} &= \frac{\mi{max}(\bigfvee \mbb{DE}_{\alpha-1},\bigfvee \mbb{D}_{\alpha-1})+\mi{min}(\bigfwedge \mbb{UE}_{\alpha-1},\bigfwedge \mbb{U}_{\alpha-1})}{2}= \\
                  &\phantom{\mbox{}=\mbox{}}
                     \frac{\mi{max}(\bigfvee \emptyset,\bigfvee \emptyset)+\mi{min}(\bigfwedge \mbb{UE}_{\alpha-1},\bigfwedge \mbb{U}_{\alpha-1})}{2}=
                     \frac{\mi{min}(\bigfwedge \mbb{UE}_{\alpha-1},\bigfwedge \mbb{U}_{\alpha-1})}{2}\in [0,1];
\end{alignat*}
(a) holds.

$\bigfvee \mbb{DE}_{\alpha-1}=\bigfvee \emptyset=0\leq \sigma_{\alpha-1}=\frac{\mi{min}(\bigfwedge \mbb{UE}_{\alpha-1},\bigfwedge \mbb{U}_{\alpha-1})}{2}\leq 
 \mi{min}(\bigfwedge \mbb{UE}_{\alpha-1},\bigfwedge \mbb{U}_{\alpha-1})\leq \bigfwedge \mbb{UE}_{\alpha-1}\leq 1$;
(b) holds.

$\bigfvee \mbb{D}_{\alpha-1}=\bigfvee \emptyset=0\leq \sigma_{\alpha-1}=\frac{\mi{min}(\bigfwedge \mbb{UE}_{\alpha-1},\bigfwedge \mbb{U}_{\alpha-1})}{2}\leq 
 \mi{min}(\bigfwedge \mbb{UE}_{\alpha-1},\bigfwedge \mbb{U}_{\alpha-1})\leq \bigfwedge \mbb{U}_{\alpha-1}\leq 1$;
(c) holds.

Case 2.8:
$\mbb{DE}_{\alpha-1}\neq \emptyset$ or $\mbb{D}_{\alpha-1}\neq \emptyset$, and $\mbb{UE}_{\alpha-1}\neq \emptyset$ or $\mbb{U}_{\alpha-1}\neq \emptyset$.
Then $\mbb{DE}_{\alpha-1}\underset{\text{(\ref{eq8jj}a)}}{\subseteq} (0,1]$,
$\mbb{D}_{\alpha-1}\underset{\text{(\ref{eq8jj}b)}}{\subseteq} [0,1)$,
$\bigfvee \mbb{DE}_{\alpha-1}, \bigfvee \mbb{D}_{\alpha-1}\in [0,1]$,
$\mi{max}(\bigfvee \mbb{DE}_{\alpha-1},\bigfvee \mbb{D}_{\alpha-1})\in [0,1]$,
$\mbb{UE}_{\alpha-1}, \mbb{U}_{\alpha-1}\underset{\text{(\ref{eq8jj}a)}}{\subseteq} (0,1]$,
$\bigfwedge \mbb{UE}_{\alpha-1}, \bigfwedge \mbb{U}_{\alpha-1}\in [0,1]$,
$\mi{min}(\bigfwedge \mbb{UE}_{\alpha-1},\bigfwedge \mbb{U}_{\alpha-1})\in [0,1]$,
\begin{equation*}
\sigma_{\alpha-1}=\frac{\mi{max}(\bigfvee \mbb{DE}_{\alpha-1},\bigfvee \mbb{D}_{\alpha-1})+\mi{min}(\bigfwedge \mbb{UE}_{\alpha-1},\bigfwedge \mbb{U}_{\alpha-1})}{2}\in [0,1];
\end{equation*}
(a) holds.

Let $\mbb{DE}_{\alpha-1}\neq \emptyset$.
Then there exists $l_{\mi{de}}=\varepsilon_{\mi{de}}\gleq \delta(\alpha-1)^{r_{\mi{de}}}\in \mi{clo}$,
$\varepsilon_{\mi{de}}\in \{\gu\}\cup \mi{GConj}_{\mc A}^{{\mc L}\cup \tilde{\mbb{W}}^*}$,
$\mi{atoms}(\varepsilon_{\mi{de}})\cup \mi{qatoms}(\varepsilon_{\mi{de}})\subseteq \mi{dom}({\mc V}_{\alpha-1})$,
$r_{\mi{de}}\in \mbb{Q}^+$, such that
$\left(\|\varepsilon_{\mi{de}}\|^{{\mc V}_{\alpha-1}}\right)^{\frac{1}{r_{\mi{de}}}}\in \mbb{DE}_{\alpha-1}\subseteq (0,1]$.
Let $\mbb{D}_{\alpha-1}\neq \emptyset$.
Then there exists $l_d=\varepsilon_d\gle \delta(\alpha-1)^{r_d}\in \langle \mbb{S}\rangle\cup \mi{clo}$,
$\varepsilon_d\in \{\gz\}\cup \mi{GConj}_{\mc A}^{{\mc L}\cup \tilde{\mbb{W}}^*}$,
$\mi{atoms}(\varepsilon_d)\cup \mi{qatoms}(\varepsilon_d)\subseteq \mi{dom}({\mc V}_{\alpha-1})$,
$r_d\in \mbb{Q}^+$, such that
$\left(\|\varepsilon_d\|^{{\mc V}_{\alpha-1}}\right)^{\frac{1}{r_d}}\in \mbb{D}_{\alpha-1}\subseteq [0,1)$.
Let $\mbb{UE}_{\alpha-1}\neq \emptyset$.
Then there exists $l_{\mi{ue}}=\delta(\alpha-1)^{r_{\mi{ue}}}\gleq \varepsilon_{\mi{ue}}\in \mi{clo}$,
$r_{\mi{ue}}\in \mbb{Q}^+$,
$\varepsilon_{\mi{ue}}\in \mi{GConj}_{\mc A}^{{\mc L}\cup \tilde{\mbb{W}}^*}$,
$\mi{atoms}(\varepsilon_{\mi{ue}})\cup \mi{qatoms}(\varepsilon_{\mi{ue}})\subseteq \mi{dom}({\mc V}_{\alpha-1})$, such that
$\left(\|\varepsilon_{\mi{ue}}\|^{{\mc V}_{\alpha-1}}\right)^{\frac{1}{r_{\mi{ue}}}}\in \mbb{UE}_{\alpha-1}\subseteq (0,1]$.
Let $\mbb{U}_{\alpha-1}\neq \emptyset$.
Then there exists $l_u=\delta(\alpha-1)^{r_u}\gle \varepsilon_u\in \mi{clo}$,
$r_u\in \mbb{Q}^+$,
$\varepsilon_u\in \{\gu\}\cup \mi{GConj}_{\mc A}^{{\mc L}\cup \tilde{\mbb{W}}^*}$,
$\mi{atoms}(\varepsilon_u)\cup \mi{qatoms}(\varepsilon_u)\subseteq \mi{dom}({\mc V}_{\alpha-1})$, such that
$\left(\|\varepsilon_u\|^{{\mc V}_{\alpha-1}}\right)^{\frac{1}{r_u}}\in \mbb{U}_{\alpha-1}\subseteq (0,1]$.
Hence, $\delta(\alpha-1)\in \mi{atoms}(\mbb{S})\cup \mi{qatoms}(\mbb{S})$ and
$\delta(\alpha-1)\in \mi{GConj}_{{\mc A}^\gu}^{{\mc L}\cup \tilde{\mbb{W}}^*}$.
We get four cases for $\mi{max}(\bigfvee \mbb{DE}_{\alpha-1},\bigfvee \mbb{D}_{\alpha-1})$ and $\mi{min}(\bigfwedge \mbb{UE}_{\alpha-1},\bigfwedge \mbb{U}_{\alpha-1})$.

Case 2.8.1:
$\bigfvee \mbb{D}_{\alpha-1}<\mi{max}(\bigfvee \mbb{DE}_{\alpha-1},\bigfvee \mbb{D}_{\alpha-1})=\bigfvee \mbb{DE}_{\alpha-1}$ and 
$\mi{min}(\bigfwedge \mbb{UE}_{\alpha-1},\bigfwedge \mbb{U}_{\alpha-1})=\bigfwedge \mbb{UE}_{\alpha-1}<\bigfwedge \mbb{U}_{\alpha-1}$.
Then
$\varepsilon_{\mi{de}}\gleq \delta(\alpha-1)^{r_{\mi{de}}}\in \mi{clo}$,
$\delta(\alpha-1)^{r_{\mi{ue}}}\gleq \varepsilon_{\mi{ue}}\in \mi{clo}$,
$(\varepsilon_{\mi{de}}\gleq \delta(\alpha-1)^{r_{\mi{de}}})^{\frac{1}{r_{\mi{de}}}}=\varepsilon_{\mi{de}}^{\frac{1}{r_{\mi{de}}}}\gleq \delta(\alpha-1)^{\frac{r_{\mi{de}}}{r_{\mi{de}}}}=
 \varepsilon_{\mi{de}}^{\frac{1}{r_{\mi{de}}}}\gleq \delta(\alpha-1)\underset{\text{(\ref{eq8d})}}{\in} \mi{clo}$,
$(\delta(\alpha-1)^{r_{\mi{ue}}}\gleq \varepsilon_{\mi{ue}})^{\frac{1}{r_{\mi{ue}}}}=\delta(\alpha-1)^{\frac{r_{\mi{ue}}}{r_{\mi{ue}}}}\gleq \varepsilon_{\mi{ue}}^{\frac{1}{r_{\mi{ue}}}}=
 \delta(\alpha-1)\gleq \varepsilon_{\mi{ue}}^{\frac{1}{r_{\mi{ue}}}}\underset{\text{(\ref{eq8d})}}{\in} \mi{clo}$,
\begin{alignat*}{1}
& \mi{reduced}((\varepsilon_{\mi{de}}^{\frac{1}{r_{\mi{de}}}}\gleq \delta(\alpha-1))\mult
               (\delta(\alpha-1)\gleq \varepsilon_{\mi{ue}}^{\frac{1}{r_{\mi{ue}}}}))= \\
& \mi{reduced}((\varepsilon_{\mi{de}}^{\frac{1}{r_{\mi{de}}}}\mult \delta(\alpha-1))\gleq 
               (\varepsilon_{\mi{ue}}^{\frac{1}{r_{\mi{ue}}}}\mult \delta(\alpha-1)))\overset{\text{(\ref{eq7h})}}{=\!\!=} \\
& \mi{reduced}(\varepsilon_{\mi{de}}^{\frac{1}{r_{\mi{de}}}}\gleq \varepsilon_{\mi{ue}}^{\frac{1}{r_{\mi{ue}}}})= \\
& \mi{reduced}^-(\varepsilon_{\mi{de}}^{\frac{1}{r_{\mi{de}}}}\gleq \varepsilon_{\mi{ue}}^{\frac{1}{r_{\mi{ue}}}})\gleq 
  \mi{reduced}^+(\varepsilon_{\mi{de}}^{\frac{1}{r_{\mi{de}}}}\gleq \varepsilon_{\mi{ue}}^{\frac{1}{r_{\mi{ue}}}})\underset{\text{(\ref{eq8c})}}{\in}
  \mi{clo},
\end{alignat*}
$\mi{atoms}(\mi{reduced}^-(\varepsilon_{\mi{de}}^{\frac{1}{r_{\mi{de}}}}\gleq \varepsilon_{\mi{ue}}^{\frac{1}{r_{\mi{ue}}}}))\cup
 \mi{qatoms}(\mi{reduced}^-(\varepsilon_{\mi{de}}^{\frac{1}{r_{\mi{de}}}}\gleq \varepsilon_{\mi{ue}}^{\frac{1}{r_{\mi{ue}}}}))\underset{\text{(\ref{eq7a})}}{\subseteq}
 \mi{atoms}(\varepsilon_{\mi{de}}^{\frac{1}{r_{\mi{de}}}})\cup \mi{qtoms}(\varepsilon_{\mi{de}}^{\frac{1}{r_{\mi{de}}}})=
 \mi{atoms}(\varepsilon_{\mi{de}})\cup \mi{qatoms}(\varepsilon_{\mi{de}})\subseteq \mi{dom}({\mc V}_{\alpha-1})$,
$\mi{atoms}(\mi{reduced}^+(\varepsilon_{\mi{de}}^{\frac{1}{r_{\mi{de}}}}\gleq \varepsilon_{\mi{ue}}^{\frac{1}{r_{\mi{ue}}}}))\cup
 \mi{qatoms}(\mi{reduced}^+(\varepsilon_{\mi{de}}^{\frac{1}{r_{\mi{de}}}}\gleq \varepsilon_{\mi{ue}}^{\frac{1}{r_{\mi{ue}}}}))\underset{\text{(\ref{eq7b})}}{\subseteq}
 \mi{atoms}(\varepsilon_{\mi{ue}}^{\frac{1}{r_{\mi{ue}}}})\cup \mi{qatoms}(\varepsilon_{\mi{ue}}^{\frac{1}{r_{\mi{ue}}}})=
 \mi{atoms}(\varepsilon_{\mi{ue}})\cup \mi{qatoms}(\varepsilon_{\mi{ue}})\subseteq \mi{dom}({\mc V}_{\alpha-1})$;
by the induction hypothesis for $\alpha-1$, 
$\|\mi{reduced}^-(\varepsilon_{\mi{de}}^{\frac{1}{r_{\mi{de}}}}\gleq \varepsilon_{\mi{ue}}^{\frac{1}{r_{\mi{ue}}}})\|^{{\mc V}_{\alpha-1}}\underset{\text{(d)}}{\leq}
 \|\mi{reduced}^+(\varepsilon_{\mi{de}}^{\frac{1}{r_{\mi{de}}}}\gleq \varepsilon_{\mi{ue}}^{\frac{1}{r_{\mi{ue}}}})\|^{{\mc V}_{\alpha-1}}$;
\begin{alignat*}{1}
& \|\varepsilon_{\mi{de}}^{\frac{1}{r_{\mi{de}}}}\|^{{\mc V}_{\alpha-1}}=\left(\|\varepsilon_{\mi{de}}\|^{{\mc V}_{\alpha-1}}\right)^{\frac{1}{r_{\mi{de}}}}\underset{\text{(\ref{eq7iii})}}{\leq}
  \|\varepsilon_{\mi{ue}}^{\frac{1}{r_{\mi{ue}}}}\|^{{\mc V}_{\alpha-1}}=\left(\|\varepsilon_{\mi{ue}}\|^{{\mc V}_{\alpha-1}}\right)^{\frac{1}{r_{\mi{ue}}}}; \\[1mm]
& 0\leq \bigfvee \mbb{D}_{\alpha-1}<
        \bigfvee \mbb{DE}_{\alpha-1}=\mi{max}(\bigfvee \mbb{DE}_{\alpha-1},\bigfvee \mbb{D}_{\alpha-1})\leq \\
&       \sigma_{\alpha-1}=\frac{\mi{max}(\bigfvee \mbb{DE}_{\alpha-1},\bigfvee \mbb{D}_{\alpha-1})+\mi{min}(\bigfwedge \mbb{UE}_{\alpha-1},\bigfwedge \mbb{U}_{\alpha-1})}{2}\leq \\
&       \bigfwedge \mbb{UE}_{\alpha-1}=\mi{min}(\bigfwedge \mbb{UE}_{\alpha-1},\bigfwedge \mbb{U}_{\alpha-1})<
        \bigfwedge \mbb{U}_{\alpha-1}\leq 1;
\end{alignat*}
(b) and (c) hold.

Case 2.8.2:
$\bigfvee \mbb{D}_{\alpha-1}<\mi{max}(\bigfvee \mbb{DE}_{\alpha-1},\bigfvee \mbb{D}_{\alpha-1})=\bigfvee \mbb{DE}_{\alpha-1}$ and 
$\mi{min}(\bigfwedge \mbb{UE}_{\alpha-1},\bigfwedge \mbb{U}_{\alpha-1})=\bigfwedge \mbb{U}_{\alpha-1}\leq \bigfwedge \mbb{UE}_{\alpha-1}$.
Then
$\varepsilon_{\mi{de}}\gleq \delta(\alpha-1)^{r_{\mi{de}}}\in \mi{clo}$,
$\delta(\alpha-1)^{r_u}\gle \varepsilon_u\in \mi{clo}$,
$(\varepsilon_{\mi{de}}\gleq \delta(\alpha-1)^{r_{\mi{de}}})^{\frac{1}{r_{\mi{de}}}}=\varepsilon_{\mi{de}}^{\frac{1}{r_{\mi{de}}}}\gleq \delta(\alpha-1)^{\frac{r_{\mi{de}}}{r_{\mi{de}}}}=
 \varepsilon_{\mi{de}}^{\frac{1}{r_{\mi{de}}}}\gleq \delta(\alpha-1)\underset{\text{(\ref{eq8d})}}{\in} \mi{clo}$,
$(\delta(\alpha-1)^{r_u}\gle \varepsilon_u)^{\frac{1}{r_u}}=\delta(\alpha-1)^{\frac{r_u}{r_u}}\gle \varepsilon_u^{\frac{1}{r_u}}=
 \delta(\alpha-1)\gle \varepsilon_u^{\frac{1}{r_u}}\underset{\text{(\ref{eq8d})}}{\in} \mi{clo}$,
\begin{alignat*}{1}
& \mi{reduced}((\varepsilon_{\mi{de}}^{\frac{1}{r_{\mi{de}}}}\gleq \delta(\alpha-1))\mult
               (\delta(\alpha-1)\gle \varepsilon_u^{\frac{1}{r_u}}))= \\
& \mi{reduced}((\varepsilon_{\mi{de}}^{\frac{1}{r_{\mi{de}}}}\mult \delta(\alpha-1))\gle
               (\varepsilon_u^{\frac{1}{r_u}}\mult \delta(\alpha-1)))\overset{\text{(\ref{eq7h})}}{=\!\!=} \\
& \mi{reduced}(\varepsilon_{\mi{de}}^{\frac{1}{r_{\mi{de}}}}\gle \varepsilon_u^{\frac{1}{r_u}})= \\
& \mi{reduced}^-(\varepsilon_{\mi{de}}^{\frac{1}{r_{\mi{de}}}}\gle \varepsilon_u^{\frac{1}{r_u}})\gle 
  \mi{reduced}^+(\varepsilon_{\mi{de}}^{\frac{1}{r_{\mi{de}}}}\gle \varepsilon_u^{\frac{1}{r_u}})\underset{\text{(\ref{eq8c})}}{\in}
  \mi{clo},
\end{alignat*}
$\mi{atoms}(\mi{reduced}^-(\varepsilon_{\mi{de}}^{\frac{1}{r_{\mi{de}}}}\gle \varepsilon_u^{\frac{1}{r_u}}))\cup
 \mi{qatoms}(\mi{reduced}^-(\varepsilon_{\mi{de}}^{\frac{1}{r_{\mi{de}}}}\gle \varepsilon_u^{\frac{1}{r_u}}))\underset{\text{(\ref{eq7a})}}{\subseteq}
 \mi{atoms}(\varepsilon_{\mi{de}}^{\frac{1}{r_{\mi{de}}}})\cup \mi{qtoms}(\varepsilon_{\mi{de}}^{\frac{1}{r_{\mi{de}}}})=
 \mi{atoms}(\varepsilon_{\mi{de}})\cup \mi{qatoms}(\varepsilon_{\mi{de}})\subseteq \mi{dom}({\mc V}_{\alpha-1})$,
$\mi{atoms}(\mi{reduced}^+(\varepsilon_{\mi{de}}^{\frac{1}{r_{\mi{de}}}}\gle \varepsilon_u^{\frac{1}{r_u}}))\cup
 \mi{qatoms}(\mi{reduced}^+(\varepsilon_{\mi{de}}^{\frac{1}{r_{\mi{de}}}}\gle \varepsilon_u^{\frac{1}{r_u}}))\underset{\text{(\ref{eq7b})}}{\subseteq}
 \mi{atoms}(\varepsilon_u^{\frac{1}{r_u}})\cup \mi{qatoms}(\varepsilon_u^{\frac{1}{r_u}})=
 \mi{atoms}(\varepsilon_u)\cup \mi{qatoms}(\varepsilon_u)\subseteq \mi{dom}({\mc V}_{\alpha-1})$;
by the induction hypothesis for $\alpha-1$, 
$\|\mi{reduced}^-(\varepsilon_{\mi{de}}^{\frac{1}{r_{\mi{de}}}}\gle \varepsilon_u^{\frac{1}{r_u}})\|^{{\mc V}_{\alpha-1}}\underset{\text{(e)}}{<}
 \|\mi{reduced}^+(\varepsilon_{\mi{de}}^{\frac{1}{r_{\mi{de}}}}\gle \varepsilon_u^{\frac{1}{r_u}})\|^{{\mc V}_{\alpha-1}}$;
\begin{alignat*}{1}
& \|\varepsilon_{\mi{de}}^{\frac{1}{r_{\mi{de}}}}\|^{{\mc V}_{\alpha-1}}=\left(\|\varepsilon_{\mi{de}}\|^{{\mc V}_{\alpha-1}}\right)^{\frac{1}{r_{\mi{de}}}}\underset{\text{(\ref{eq7iii})}}{\leq}
  \|\varepsilon_u^{\frac{1}{r_u}}\|^{{\mc V}_{\alpha-1}}=\left(\|\varepsilon_u\|^{{\mc V}_{\alpha-1}}\right)^{\frac{1}{r_u}}; \\[1mm]
& 0\leq \bigfvee \mbb{D}_{\alpha-1}<
        \bigfvee \mbb{DE}_{\alpha-1}=\mi{max}(\bigfvee \mbb{DE}_{\alpha-1},\bigfvee \mbb{D}_{\alpha-1})\leq \\
&       \sigma_{\alpha-1}=\frac{\mi{max}(\bigfvee \mbb{DE}_{\alpha-1},\bigfvee \mbb{D}_{\alpha-1})+\mi{min}(\bigfwedge \mbb{UE}_{\alpha-1},\bigfwedge \mbb{U}_{\alpha-1})}{2}\leq \\
&       \bigfwedge \mbb{U}_{\alpha-1}=\mi{min}(\bigfwedge \mbb{UE}_{\alpha-1},\bigfwedge \mbb{U}_{\alpha-1})\leq
        \bigfwedge \mbb{UE}_{\alpha-1}\leq 1;
\end{alignat*}
(b) and (c) hold.

Case 2.8.3:
$\bigfvee \mbb{DE}_{\alpha-1}\leq \mi{max}(\bigfvee \mbb{DE}_{\alpha-1},\bigfvee \mbb{D}_{\alpha-1})=\bigfvee \mbb{D}_{\alpha-1}$ and
$\mi{min}(\bigfwedge \mbb{UE}_{\alpha-1},\bigfwedge \mbb{U}_{\alpha-1})=\bigfwedge \mbb{UE}_{\alpha-1}<\bigfwedge \mbb{U}_{\alpha-1}$.
We get two cases for $l_d\in \langle \mbb{S}\rangle\cup \mi{clo}$.

Case 2.8.3.1:
$l_d=\varepsilon_d\gle \delta(\alpha-1)^{r_d}\in \langle \mbb{S}\rangle-\mi{clo}$.
Then $\delta(\alpha-1)\in \mi{atoms}(\mbb{S})\cup \mi{qatoms}(\mbb{S})$, and
by (\ref{eq8az}) for $\delta(\alpha-1)$, either $\delta(\alpha-1)\geql \gz\in \mbb{S}$ or $\gz\gle \delta(\alpha-1)\in \mbb{S}$.
We get two cases for $\delta(\alpha-1)$.

Case 2.8.3.1.1:
$\delta(\alpha-1)\geql \gz\in \mbb{S}$.
Then $\delta(\alpha-1)\geql \gz\in \langle \mbb{S}\rangle$;
$\|\gz\|^{{\mc V}_{\alpha-1}}=0\in \mbb{E}_{\alpha-1}\neq \emptyset$, which is a contradiction with $\mbb{E}_{\alpha-1}=\emptyset$.

Case 2.8.3.1.2:
$\gz\gle \delta(\alpha-1)\in \mbb{S}$.
We get two cases for $\varepsilon_d$.

Case 2.8.3.1.2.1:
Either $\varepsilon_d=\gz$ or there exists $a^*\in \mi{atoms}(\varepsilon_d)\cup \mi{qatoms}(\varepsilon_d)$ such that $a^*\geql \gz\in \mbb{S}$.
Then either $\left(\|\varepsilon_d\|^{{\mc V}_{\alpha-1}}\right)^{\frac{1}{r_d}}=\left(\|\gz\|^{{\mc V}_{\alpha-1}}\right)^{\frac{1}{r_d}}=0$;
or $a^*\in \mi{atoms}(\varepsilon_d)\cup \mi{qatoms}(\varepsilon_d)\subseteq \mi{dom}({\mc V}_{\alpha-1})$,
$a^*\geql \gz\in \langle \mbb{S}\rangle$,
$\mi{dom}({\mc V}_{\alpha-1})=\mi{tcons}(\mbb{S})\cup \delta[\alpha-1]$,
$a^*\in \delta[\alpha-1]$;
by the induction hypothesis for $\alpha-1$, ${\mc V}_{\alpha-1}(a^*)\overset{\text{(f)}}{=\!\!=} 0$;
$\|\varepsilon_d\|^{{\mc V}_{\alpha-1}}=0$,
$\left(\|\varepsilon_d\|^{{\mc V}_{\alpha-1}}\right)^{\frac{1}{r_d}}=0$;
\begin{equation*}
\left(\|\varepsilon_d\|^{{\mc V}_{\alpha-1}}\right)^{\frac{1}{r_d}}=0<\left(\|\varepsilon_{\mi{ue}}\|^{{\mc V}_{\alpha-1}}\right)^{\frac{1}{r_{\mi{ue}}}}\in (0,1].
\end{equation*}

Case 2.8.3.1.2.2:
$\varepsilon_d\neq \gz$, and for all $a\in \mi{atoms}(\varepsilon_d)\cup \mi{qatoms}(\varepsilon_d)$, $a\geql \gz\not\in \mbb{S}$.
Then $\varepsilon_d\gle \delta(\alpha-1)^{r_d}\in \langle \mbb{S}\rangle-\mi{clo}$,
$\varepsilon_d\in \{\gz\}\cup \mi{GConj}_{\mc A}^{{\mc L}\cup \tilde{\mbb{W}}^*}$,
$\varepsilon_d, \delta(\alpha-1)^{r_d}\in \mi{GConj}_{{\mc A}^\gu}^{{\mc L}\cup \tilde{\mbb{W}}^*}=\mi{GConj}_{\mc A}^{{\mc L}\cup \tilde{\mbb{W}}^*}$,
${\mc A}^\gu=\mi{atoms}(\mbb{S})\cup \{\gu\}\cup (\mi{tcons}(\mbb{S})\cap \overline{C}_{\mc L})\cup \mi{qatoms}(\mbb{S})\subseteq
             \mi{GAtom}_{{\mc L}\cup \tilde{\mbb{W}}^*}\cup \{\gu\}\cup \overline{C}_{\mc L}\cup \mi{GQAtom}_{{\mc L}\cup \tilde{\mbb{W}}^*}$,
$\varepsilon_d\gle \delta(\alpha-1)^{r_d}\in \mi{GOrdLit}_{{\mc A}^\gu}^{{\mc L}\cup \tilde{\mbb{W}}^*}\subseteq
                                             \mi{GOrdLit}_{\mi{GAtom}_{{\mc L}\cup \tilde{\mbb{W}}^*}\cup \{\gu\}\cup \overline{C}_{\mc L}\cup \mi{GQAtom}_{{\mc L}\cup \tilde{\mbb{W}}^*}}^{{\mc L}\cup \tilde{\mbb{W}}^*}$,
$\delta(\alpha-1)\in \mi{atoms}(\mbb{S})\cup \mi{qatoms}(\mbb{S})$,
$\delta(\alpha-1)\not\in \mi{dom}({\mc V}_{\alpha-1})\supseteq \mi{atoms}(\varepsilon_d)\cup \mi{qatoms}(\varepsilon_d)$,
$\delta(\alpha-1)^{r_d}\neq \gz$,
$\varepsilon_d\neq \gu$,
$\varepsilon_d\not\sqsubseteq \delta(\alpha-1)^{r_d}$;
$\varepsilon_d\gle \delta(\alpha-1)^{r_d}$ is not a contradiction; 
$\delta(\alpha-1)^{r_d}\neq \gu$;
$\varepsilon_d\gle \delta(\alpha-1)^{r_d}$ is not a tautology;
$\mi{atoms}(\varepsilon_d)\cup \mi{tcons}(\varepsilon_d)\cup \mi{qatoms}(\varepsilon_d)\subseteq {\mc A}^\gu=\mi{atoms}(\mbb{S})\cup \{\gu\}\cup (\mi{tcons}(\mbb{S})\cap \overline{C}_{\mc L})\cup \mi{qatoms}(\mbb{S})$;
for all $a\in \mi{atoms}(\varepsilon_d)\cup \mi{qatoms}(\varepsilon_d)\subseteq \mi{atoms}(\mbb{S})\cup \mi{qatoms}(\mbb{S})$, $\gz\gle a\underset{\text{(\ref{eq8az})}}{\in} \mbb{S}$;
$\gz\gle \delta(\alpha-1)\in \mbb{S}$;
$\{\varepsilon_d\gle \delta(\alpha-1)^{r_d}\}\subseteq \mbb{S}$ is guarded with respect to $\mbb{S}$;
$\varepsilon_d\gle \delta(\alpha-1)^{r_d}=\mi{reduced}(\varepsilon_d\gle \delta(\alpha-1)^{r_d})\in \mi{clo}$, which is a contradiction with $\varepsilon_d\gle \delta(\alpha-1)^{r_d}\not\in \mi{clo}$.

Case 2.8.3.2:
$l_d=\varepsilon_d\gle \delta(\alpha-1)^{r_d}\in \mi{clo}$.
Then
$\delta(\alpha-1)^{r_{\mi{ue}}}\gleq \varepsilon_{\mi{ue}}\in \mi{clo}$,
$(\varepsilon_d\gle \delta(\alpha-1)^{r_d})^{\frac{1}{r_d}}=\varepsilon_d^{\frac{1}{r_d}}\gle \delta(\alpha-1)^{\frac{r_d}{r_d}}=
 \varepsilon_d^{\frac{1}{r_d}}\gle \delta(\alpha-1)\underset{\text{(\ref{eq8d})}}{\in} \mi{clo}$,
$(\delta(\alpha-1)^{r_{\mi{ue}}}\gleq \varepsilon_{\mi{ue}})^{\frac{1}{r_{\mi{ue}}}}=\delta(\alpha-1)^{\frac{r_{\mi{ue}}}{r_{\mi{ue}}}}\gleq \varepsilon_{\mi{ue}}^{\frac{1}{r_{\mi{ue}}}}=
 \delta(\alpha-1)\gleq \varepsilon_{\mi{ue}}^{\frac{1}{r_{\mi{ue}}}}\underset{\text{(\ref{eq8d})}}{\in} \mi{clo}$,
\begin{alignat*}{1}
& \mi{reduced}((\varepsilon_d^{\frac{1}{r_d}}\gle \delta(\alpha-1))\mult
               (\delta(\alpha-1)\gleq \varepsilon_{\mi{ue}}^{\frac{1}{r_{\mi{ue}}}}))= \\
& \mi{reduced}((\varepsilon_d^{\frac{1}{r_d}}\mult \delta(\alpha-1))\gle 
               (\varepsilon_{\mi{ue}}^{\frac{1}{r_{\mi{ue}}}}\mult \delta(\alpha-1)))\overset{\text{(\ref{eq7h})}}{=\!\!=} \\
& \mi{reduced}(\varepsilon_d^{\frac{1}{r_d}}\gle \varepsilon_{\mi{ue}}^{\frac{1}{r_{\mi{ue}}}})= \\
& \mi{reduced}^-(\varepsilon_d^{\frac{1}{r_d}}\gle \varepsilon_{\mi{ue}}^{\frac{1}{r_{\mi{ue}}}})\gle 
  \mi{reduced}^+(\varepsilon_d^{\frac{1}{r_d}}\gle \varepsilon_{\mi{ue}}^{\frac{1}{r_{\mi{ue}}}})\underset{\text{(\ref{eq8c})}}{\in}
  \mi{clo},
\end{alignat*}
$\mi{atoms}(\mi{reduced}^-(\varepsilon_d^{\frac{1}{r_d}}\gle \varepsilon_{\mi{ue}}^{\frac{1}{r_{\mi{ue}}}}))\cup
 \mi{qatoms}(\mi{reduced}^-(\varepsilon_d^{\frac{1}{r_d}}\gle \varepsilon_{\mi{ue}}^{\frac{1}{r_{\mi{ue}}}}))\underset{\text{(\ref{eq7a})}}{\subseteq}
 \mi{atoms}(\varepsilon_d^{\frac{1}{r_d}})\cup \mi{qtoms}(\varepsilon_d^{\frac{1}{r_d}})=
 \mi{atoms}(\varepsilon_d)\cup \mi{qatoms}(\varepsilon_d)\subseteq \mi{dom}({\mc V}_{\alpha-1})$,
$\mi{atoms}(\mi{reduced}^+(\varepsilon_d^{\frac{1}{r_d}}\gle \varepsilon_{\mi{ue}}^{\frac{1}{r_{\mi{ue}}}}))\cup
 \mi{qatoms}(\mi{reduced}^+(\varepsilon_d^{\frac{1}{r_d}}\gle \varepsilon_{\mi{ue}}^{\frac{1}{r_{\mi{ue}}}}))\underset{\text{(\ref{eq7b})}}{\subseteq}
 \mi{atoms}(\varepsilon_{\mi{ue}}^{\frac{1}{r_{\mi{ue}}}})\cup \mi{qatoms}(\varepsilon_{\mi{ue}}^{\frac{1}{r_{\mi{ue}}}})=
 \mi{atoms}(\varepsilon_{\mi{ue}})\cup \mi{qatoms}(\varepsilon_{\mi{ue}})\subseteq \mi{dom}({\mc V}_{\alpha-1})$;
by the induction hypothesis for $\alpha-1$, 
$\|\mi{reduced}^-(\varepsilon_d^{\frac{1}{r_d}}\gle \varepsilon_{\mi{ue}}^{\frac{1}{r_{\mi{ue}}}})\|^{{\mc V}_{\alpha-1}}\underset{\text{(e)}}{<}
 \|\mi{reduced}^+(\varepsilon_d^{\frac{1}{r_d}}\gle \varepsilon_{\mi{ue}}^{\frac{1}{r_{\mi{ue}}}})\|^{{\mc V}_{\alpha-1}}$;
\begin{equation*}
\|\varepsilon_d^{\frac{1}{r_d}}\|^{{\mc V}_{\alpha-1}}=\left(\|\varepsilon_d\|^{{\mc V}_{\alpha-1}}\right)^{\frac{1}{r_d}}\underset{\text{(\ref{eq7iii})}}{\leq}
\|\varepsilon_{\mi{ue}}^{\frac{1}{r_{\mi{ue}}}}\|^{{\mc V}_{\alpha-1}}=\left(\|\varepsilon_{\mi{ue}}\|^{{\mc V}_{\alpha-1}}\right)^{\frac{1}{r_{\mi{ue}}}}.
\end{equation*}

So, in both Cases 2.8.3.1 and 2.8.3.2, 
\begin{alignat*}{1}
& \left(\|\varepsilon_d\|^{{\mc V}_{\alpha-1}}\right)^{\frac{1}{r_d}}\leq \left(\|\varepsilon_{\mi{ue}}\|^{{\mc V}_{\alpha-1}}\right)^{\frac{1}{r_{\mi{ue}}}}; \\[1mm]
& 0\leq \bigfvee \mbb{DE}_{\alpha-1}\leq
        \bigfvee \mbb{D}_{\alpha-1}=\mi{max}(\bigfvee \mbb{DE}_{\alpha-1},\bigfvee \mbb{D}_{\alpha-1})\leq \\
&       \sigma_{\alpha-1}=\frac{\mi{max}(\bigfvee \mbb{DE}_{\alpha-1},\bigfvee \mbb{D}_{\alpha-1})+\mi{min}(\bigfwedge \mbb{UE}_{\alpha-1},\bigfwedge \mbb{U}_{\alpha-1})}{2}\leq \\
&       \bigfwedge \mbb{UE}_{\alpha-1}=\mi{min}(\bigfwedge \mbb{UE}_{\alpha-1},\bigfwedge \mbb{U}_{\alpha-1})<
        \bigfwedge \mbb{U}_{\alpha-1}\leq 1;
\end{alignat*}
(b) and (c) hold.

Case 2.8.4:
$\bigfvee \mbb{DE}_{\alpha-1}\leq \mi{max}(\bigfvee \mbb{DE}_{\alpha-1},\bigfvee \mbb{D}_{\alpha-1})=\bigfvee \mbb{D}_{\alpha-1}$ and
$\mi{min}(\bigfwedge \mbb{UE}_{\alpha-1},\bigfwedge \mbb{U}_{\alpha-1})=\bigfwedge \mbb{U}_{\alpha-1}\leq \bigfwedge \mbb{UE}_{\alpha-1}$.
We get two cases for $l_d\in \langle \mbb{S}\rangle\cup \mi{clo}$.

Case 2.8.4.1:
$l_d=\varepsilon_d\gle \delta(\alpha-1)^{r_d}\in \langle \mbb{S}\rangle-\mi{clo}$.
Then $\delta(\alpha-1)\in \mi{atoms}(\mbb{S})\cup \mi{qatoms}(\mbb{S})$, and
by (\ref{eq8az}) for $\delta(\alpha-1)$, either $\delta(\alpha-1)\geql \gz\in \mbb{S}$ or $\gz\gle \delta(\alpha-1)\in \mbb{S}$.
We get two cases for $\delta(\alpha-1)$.

Case 2.8.4.1.1:
$\delta(\alpha-1)\geql \gz\in \mbb{S}$.
The same as Case 2.8.3.1.1.

Case 2.8.4.1.2:
$\gz\gle \delta(\alpha-1)\in \mbb{S}$.
We get two cases for $\varepsilon_d$.

Case 2.8.4.1.2.1:
Either $\varepsilon_d=\gz$ or there exists $a^*\in \mi{atoms}(\varepsilon_d)\cup \mi{qatoms}(\varepsilon_d)$ such that $a^*\geql \gz\in \mbb{S}$.
We get from Case 2.8.3.1.2.1 that
\begin{equation*}
\left(\|\varepsilon_d\|^{{\mc V}_{\alpha-1}}\right)^{\frac{1}{r_d}}=0<\left(\|\varepsilon_u\|^{{\mc V}_{\alpha-1}}\right)^{\frac{1}{r_u}}\in (0,1].
\end{equation*}

Case 2.8.4.1.2.2:
$\varepsilon_d\neq \gz$, and for all $a\in \mi{atoms}(\varepsilon_d)\cup \mi{qatoms}(\varepsilon_d)$, $a\geql \gz\not\in \mbb{S}$.
The same as Case 2.8.3.1.2.2.

Case 2.8.4.2:
$l_d=\varepsilon_d\gle \delta(\alpha-1)^{r_d}\in \mi{clo}$.
Then
$\delta(\alpha-1)^{r_u}\gle \varepsilon_u\in \mi{clo}$,
$(\varepsilon_d\gle \delta(\alpha-1)^{r_d})^{\frac{1}{r_d}}=\varepsilon_d^{\frac{1}{r_d}}\gle \delta(\alpha-1)^{\frac{r_d}{r_d}}=
 \varepsilon_d^{\frac{1}{r_d}}\gle \delta(\alpha-1)\underset{\text{(\ref{eq8d})}}{\in} \mi{clo}$,
$(\delta(\alpha-1)^{r_u}\gle \varepsilon_u)^{\frac{1}{r_u}}=\delta(\alpha-1)^{\frac{r_u}{r_u}}\gle \varepsilon_u^{\frac{1}{r_u}}=
 \delta(\alpha-1)\gle \varepsilon_u^{\frac{1}{r_u}}\underset{\text{(\ref{eq8d})}}{\in} \mi{clo}$,
\begin{alignat*}{1}
& \mi{reduced}((\varepsilon_d^{\frac{1}{r_d}}\gle \delta(\alpha-1))\mult
               (\delta(\alpha-1)\gle \varepsilon_u^{\frac{1}{r_u}}))= \\
& \mi{reduced}((\varepsilon_d^{\frac{1}{r_d}}\mult \delta(\alpha-1))\gle 
               (\varepsilon_u^{\frac{1}{r_u}}\mult \delta(\alpha-1)))\overset{\text{(\ref{eq7h})}}{=\!\!=} \\
& \mi{reduced}(\varepsilon_d^{\frac{1}{r_d}}\gle \varepsilon_u^{\frac{1}{r_u}})= \\
& \mi{reduced}^-(\varepsilon_d^{\frac{1}{r_d}}\gle \varepsilon_u^{\frac{1}{r_u}})\gle 
  \mi{reduced}^+(\varepsilon_d^{\frac{1}{r_d}}\gle \varepsilon_u^{\frac{1}{r_u}})\underset{\text{(\ref{eq8c})}}{\in}
  \mi{clo},
\end{alignat*}
$\mi{atoms}(\mi{reduced}^-(\varepsilon_d^{\frac{1}{r_d}}\gle \varepsilon_u^{\frac{1}{r_u}}))\cup
 \mi{qatoms}(\mi{reduced}^-(\varepsilon_d^{\frac{1}{r_d}}\gle \varepsilon_u^{\frac{1}{r_u}}))\underset{\text{(\ref{eq7a})}}{\subseteq}
 \mi{atoms}(\varepsilon_d^{\frac{1}{r_d}})\cup \mi{qtoms}(\varepsilon_d^{\frac{1}{r_d}})=
 \mi{atoms}(\varepsilon_d)\cup \mi{qatoms}(\varepsilon_d)\subseteq \mi{dom}({\mc V}_{\alpha-1})$,
$\mi{atoms}(\mi{reduced}^+(\varepsilon_d^{\frac{1}{r_d}}\gle \varepsilon_u^{\frac{1}{r_u}}))\cup
 \mi{qatoms}(\mi{reduced}^+(\varepsilon_d^{\frac{1}{r_d}}\gle \varepsilon_u^{\frac{1}{r_u}}))\underset{\text{(\ref{eq7b})}}{\subseteq}
 \mi{atoms}(\varepsilon_u^{\frac{1}{r_u}})\cup \mi{qatoms}(\varepsilon_u^{\frac{1}{r_u}})=
 \mi{atoms}(\varepsilon_u)\cup \mi{qatoms}(\varepsilon_u)\subseteq \mi{dom}({\mc V}_{\alpha-1})$;
by the induction hypothesis for $\alpha-1$, 
$\|\mi{reduced}^-(\varepsilon_d^{\frac{1}{r_d}}\gle \varepsilon_u^{\frac{1}{r_u}})\|^{{\mc V}_{\alpha-1}}\underset{\text{(e)}}{<}
 \|\mi{reduced}^+(\varepsilon_d^{\frac{1}{r_d}}\gle \varepsilon_u^{\frac{1}{r_u}})\|^{{\mc V}_{\alpha-1}}$;
\begin{equation*}
\|\varepsilon_d^{\frac{1}{r_d}}\|^{{\mc V}_{\alpha-1}}=\left(\|\varepsilon_d\|^{{\mc V}_{\alpha-1}}\right)^{\frac{1}{r_d}}\underset{\text{(\ref{eq7iii})}}{\leq}
\|\varepsilon_u^{\frac{1}{r_u}}\|^{{\mc V}_{\alpha-1}}=\left(\|\varepsilon_u\|^{{\mc V}_{\alpha-1}}\right)^{\frac{1}{r_u}}.
\end{equation*}

So, in both Cases 2.8.4.1 and 2.8.4.2, 
\begin{alignat*}{1}
& \left(\|\varepsilon_d\|^{{\mc V}_{\alpha-1}}\right)^{\frac{1}{r_d}}\leq \left(\|\varepsilon_u\|^{{\mc V}_{\alpha-1}}\right)^{\frac{1}{r_u}}; \\[1mm]
& 0\leq \bigfvee \mbb{DE}_{\alpha-1}\leq
        \bigfvee \mbb{D}_{\alpha-1}=\mi{max}(\bigfvee \mbb{DE}_{\alpha-1},\bigfvee \mbb{D}_{\alpha-1})\leq \\
&       \sigma_{\alpha-1}=\frac{\mi{max}(\bigfvee \mbb{DE}_{\alpha-1},\bigfvee \mbb{D}_{\alpha-1})+\mi{min}(\bigfwedge \mbb{UE}_{\alpha-1},\bigfwedge \mbb{U}_{\alpha-1})}{2}\leq \\
&       \bigfwedge \mbb{U}_{\alpha-1}=\mi{min}(\bigfwedge \mbb{UE}_{\alpha-1},\bigfwedge \mbb{U}_{\alpha-1})\leq
        \bigfwedge \mbb{UE}_{\alpha-1}\leq 1;
\end{alignat*}
(b) and (c) hold.

So, in all Cases 2.5--2.8, (\ref{eq8j}) holds.
\qed
\end{proof}

\subsection{Full proof of the points (a--g) of Case 2 (the induction case) of the statement (\ref{eq8f}) of Theorem \ref{T3}}
\label{S7.12}

\begin{proof}   
We get that $\alpha-1<\xi$,
$\delta(\alpha-1)\in \mi{atoms}(\mbb{S})\cup \mi{qatoms}(\mbb{S})$;
by the induction hypothesis (a) for $\alpha-1$,
${\mc V}_{\alpha-1}$ is a partial valuation ${\mc V}_{\alpha-1} : \mi{tcons}(\mbb{S})\cup \delta[\alpha-1]\longrightarrow [0,1]$, 
$\delta(\alpha-1)\not\in \mi{dom}({\mc V}_{\alpha-1})=\mi{tcons}(\mbb{S})\cup \delta[\alpha-1]\subseteq {\mc A}$;
${\mc V}_\alpha={\mc V}_{\alpha-1}\cup \{(\delta(\alpha-1),\sigma_{\alpha-1})\}$,
either $\mbb{E}_{\alpha-1}=\emptyset$, $\sigma_{\alpha-1}\underset{\text{(\ref{eq8j}a)}}{\in} [0,1]$,
or $\mbb{E}_{\alpha-1}\neq \emptyset$, $\sigma_{\alpha-1}\underset{\text{(\ref{eq8g})}}{\in} [0,1]$;
$\sigma_{\alpha-1}^\lambda\in [0,1]$,
$\mi{tcons}(\mbb{S})\cup \delta[\alpha-1]\cup \{\delta(\alpha-1)\}=\mi{tcons}(\mbb{S})\cup \delta[\alpha]$;
${\mc V}_\alpha$ is a partial valuation ${\mc V}_\alpha: \mi{tcons}(\mbb{S})\cup \delta[\alpha]\longrightarrow [0,1]$; 
$\alpha\leq \xi$,
$\delta[\alpha]\subseteq \mi{atoms}(\mbb{S})\cup \mi{qatoms}(\mbb{S})\subseteq {\mc A}$,
$\delta[\alpha]\subseteq \mi{dom}({\mc V}_\alpha)=\mi{tcons}(\mbb{S})\cup \delta[\alpha]=
                         \mi{dom}({\mc V}_{\alpha-1})\cup \{\delta(\alpha-1)\}=\mi{tcons}(\mbb{S})\cup \delta[\alpha-1]\cup \{\delta(\alpha-1)\}\subseteq {\mc A}$,
$\delta[\alpha-1]\subseteq \mi{dom}({\mc V}_{\alpha-1})\subseteq \mi{dom}({\mc V}_\alpha)$;
(a) holds.

For all $\beta\leq \alpha$, 
either $\beta\leq \alpha-1$; 
by the induction hypothesis for $\alpha-1$, ${\mc V}_\beta\underset{\text{(b)}}{\subseteq} {\mc V}_{\alpha-1}\subseteq {\mc V}_\alpha$;
or $\beta=\alpha$, ${\mc V}_\beta={\mc V}_\alpha$;
${\mc V}_\beta\subseteq {\mc V}_\alpha$;
(b) holds.

Let $\varepsilon_1, \varepsilon_2\in \{\gu\}\cup \mi{GConj}_{{\mc A}^\gu}^{{\mc L}\cup \tilde{\mbb{W}}^*}$ such that 
$\mi{atoms}(\varepsilon_1)\cup \mi{qatoms}(\varepsilon_1), \mi{atoms}(\varepsilon_2)\cup \mi{qatoms}(\varepsilon_2)\subseteq \mi{dom}({\mc V}_\alpha)=
                                                                                                                             \mi{dom}({\mc V}_{\alpha-1})\cup \{\delta(\alpha-1)\}$.
Then $\delta(\alpha-1)\not\in \mi{dom}({\mc V}_{\alpha-1})$.
We distinguish two cases for $\mi{atoms}(\varepsilon_1)\cup \mi{qatoms}(\varepsilon_1), \mi{atoms}(\varepsilon_2)\cup \mi{qatoms}(\varepsilon_2)\subseteq \mi{dom}({\mc V}_{\alpha-1})\cup \{\delta(\alpha-1)\}$.

Case 2.9:
$\mi{atoms}(\varepsilon_1)\cup \mi{qatoms}(\varepsilon_1), \mi{atoms}(\varepsilon_2)\cup \mi{qatoms}(\varepsilon_2)\subseteq \mi{dom}({\mc V}_{\alpha-1})\subseteq \mi{dom}({\mc V}_\alpha)$.
Then, by the induction hypothesis for $\alpha-1<\alpha$,
if $\varepsilon_1\geql \varepsilon_2\in \mi{clo}$, 
$\|\varepsilon_1\|^{{\mc V}_\alpha}\overset{\text{(b)}}{=\!\!=} \|\varepsilon_1\|^{{\mc V}_{\alpha-1}}\overset{\text{(c)}}{=\!\!=} 
 \|\varepsilon_2\|^{{\mc V}_{\alpha-1}}\overset{\text{(b)}}{=\!\!=} \|\varepsilon_2\|^{{\mc V}_\alpha}$;
(c) holds;
if $\varepsilon_1\gleq \varepsilon_2\in \mi{clo}$, 
$\|\varepsilon_1\|^{{\mc V}_\alpha}\overset{\text{(b)}}{=\!\!=} \|\varepsilon_1\|^{{\mc V}_{\alpha-1}}\underset{\text{(d)}}{\leq}
 \|\varepsilon_2\|^{{\mc V}_{\alpha-1}}\overset{\text{(b)}}{=\!\!=} \|\varepsilon_2\|^{{\mc V}_\alpha}$;
(d) holds;
if $\varepsilon_1\gle \varepsilon_2\in \mi{clo}$, 
$\|\varepsilon_1\|^{{\mc V}_\alpha}\overset{\text{(b)}}{=\!\!=} \|\varepsilon_1\|^{{\mc V}_{\alpha-1}}\underset{\text{(e)}}{<}
 \|\varepsilon_2\|^{{\mc V}_{\alpha-1}}\overset{\text{(b)}}{=\!\!=} \|\varepsilon_2\|^{{\mc V}_\alpha}$;
(e) holds.

Case 2.10:
$\delta(\alpha-1)\in \mi{atoms}(\varepsilon_1)\cup \mi{qatoms}(\varepsilon_1)$ or $\delta(\alpha-1)\in \mi{atoms}(\varepsilon_2)\cup \mi{qatoms}(\varepsilon_2)$.
Let $\varepsilon_1\diamond \varepsilon_2\in \mi{clo}$, $\diamond\in \{\geql,\gleq,\gle\}$.
Then $(\mi{atoms}(\varepsilon_1)\cup \mi{qatoms}(\varepsilon_1))\cap (\mi{atoms}(\varepsilon_2)\cup \mi{qatoms}(\varepsilon_2))\overset{\text{(\ref{eq8aaa})}}{=\!\!=} \emptyset$,
either $\delta(\alpha-1)\in \mi{atoms}(\varepsilon_1)\cup \mi{qatoms}(\varepsilon_1)$ or $\delta(\alpha-1)\in \mi{atoms}(\varepsilon_2)\cup \mi{qatoms}(\varepsilon_2)$. 
We get two cases for $\mbb{E}_{\alpha-1}$.

Case 2.10.1:
$\mbb{E}_{\alpha-1}=\emptyset$.
Then either $\delta(\alpha-1)\in \mi{atoms}(\varepsilon_1)\cup \mi{qatoms}(\varepsilon_1)$ or $\delta(\alpha-1)\in \mi{atoms}(\varepsilon_2)\cup \mi{qatoms}(\varepsilon_2)$. 
We distinguish two cases for $\mi{atoms}(\varepsilon_1)\cup \mi{qatoms}(\varepsilon_1)$ and $\mi{atoms}(\varepsilon_2)\cup \mi{qatoms}(\varepsilon_2)$.

Case 2.10.1.1:
$\delta(\alpha-1)\in \mi{atoms}(\varepsilon_1)\cup \mi{qatoms}(\varepsilon_1)$ and $\delta(\alpha-1)\not\in \mi{atoms}(\varepsilon_2)\cup \mi{qatoms}(\varepsilon_2)$.
Then $\varepsilon_1=\upsilon_1\mult \delta(\alpha-1)^r\in \mi{GConj}_{{\mc A}^\gu}^{{\mc L}\cup \tilde{\mbb{W}}^*}$, $\upsilon_1\in \{\gu\}\cup \mi{GConj}_{{\mc A}^\gu}^{{\mc L}\cup \tilde{\mbb{W}}^*}$, $r\in \mbb{Q}^+$,
$\delta(\alpha-1)\not\in \mi{atoms}(\upsilon_1)\cup \mi{qatoms}(\upsilon_1)\subseteq \mi{atoms}(\varepsilon_1)\cup \mi{qatoms}(\varepsilon_1)\subseteq \mi{dom}({\mc V}_{\alpha-1})\cup \{\delta(\alpha-1)\}$,
$\delta(\alpha-1)\not\in \mi{dom}({\mc V}_{\alpha-1})$,
$\mi{atoms}(\upsilon_1)\cup \mi{qatoms}(\upsilon_1)=(\mi{atoms}(\upsilon_1)\cup \mi{qatoms}(\upsilon_1))-\{\delta(\alpha-1)\}\subseteq 
                                                    (\mi{dom}({\mc V}_{\alpha-1})\cup \{\delta(\alpha-1)\})-\{\delta(\alpha-1)\}=
                                                    (\mi{dom}({\mc V}_{\alpha-1})-\{\delta(\alpha-1)\})\cup (\{\delta(\alpha-1)\}-\{\delta(\alpha-1)\})=
                                                    \mi{dom}({\mc V}_{\alpha-1})$,
$\delta(\alpha-1)\not\in \mi{atoms}(\varepsilon_2)\cup \mi{qatoms}(\varepsilon_2)\subseteq \mi{dom}({\mc V}_{\alpha-1})\cup \{\delta(\alpha-1)\}$,
$\mi{atoms}(\varepsilon_2)\cup \mi{qatoms}(\varepsilon_2)=(\mi{atoms}(\varepsilon_2)\cup \mi{qatoms}(\varepsilon_2))-\{\delta(\alpha-1)\}\subseteq
                                                          (\mi{dom}({\mc V}_{\alpha-1})\cup \{\delta(\alpha-1)\})-\{\delta(\alpha-1)\}=
                                                          \mi{dom}({\mc V}_{\alpha-1})$.
We get three cases for $\diamond\in \{\geql,\gleq,\gle\}$.

Case 2.10.1.1.1:
$\diamond=\geql$.
Then $\mbb{E}_{\alpha-1}=\emptyset$,
$\varepsilon_1\diamond \varepsilon_2=\varepsilon_1\geql \varepsilon_2=(\upsilon_1\mult \delta(\alpha-1)^r)\geql \varepsilon_2\in \mi{clo}$,
$\mi{atoms}(\varepsilon_1)\cup \mi{qatoms}(\varepsilon_1)=\mi{atoms}(\upsilon_1\mult \delta(\alpha-1)^r)\cup \mi{qatoms}(\upsilon_1\mult \delta(\alpha-1)^r),
 \mi{atoms}(\varepsilon_2)\cup \mi{qatoms}(\varepsilon_2)\subseteq \mi{dom}({\mc V}_\alpha)$,
$\varepsilon_2\in \{\gu\}\cup \mi{GConj}_{{\mc A}^\gu}^{{\mc L}\cup \tilde{\mbb{W}}^*}$,
$\delta(\alpha-1)\in \mi{atoms}(\mbb{S})\cup \mi{qatoms}(\mbb{S})$,
$\delta(\alpha-1)^r, \upsilon_1\mult \delta(\alpha-1)^r\in \mi{GConj}_{{\mc A}^\gu}^{{\mc L}\cup \tilde{\mbb{W}}^*}$,
$\mi{atoms}(\upsilon_1\mult \delta(\alpha-1)^r)\cup \mi{tcons}(\upsilon_1\mult \delta(\alpha-1)^r)\cup \mi{qatoms}(\upsilon_1\mult \delta(\alpha-1)^r), \mi{atoms}(\varepsilon_2)\cup \mi{tcons}(\varepsilon_2)\cup \mi{qatoms}(\varepsilon_2)\subseteq 
 {\mc A}^\gu=\mi{atoms}(\mbb{S})\cup \{\gu\}\cup (\mi{tcons}(\mbb{S})\cap \overline{C}_{\mc L})\cup \mi{qatoms}(\mbb{S})$,
$\mi{tcons}(\upsilon_1\mult \delta(\alpha-1)^r)\subseteq \overline{C}_{\mc L}$,
$\mi{tcons}(\varepsilon_2)\subseteq \{\gu\}\cup \overline{C}_{\mc L}$;
there exist $\{l_0,\dots,l_n\}\subseteq \mbb{S}$ being guarded with respect to $\mbb{S}$,
$\langle l_0\rangle,\dots,\langle l_n\rangle\in \langle \mbb{S}\rangle$, $r_0,\dots,r_n\in \mbb{Q}^+$ satisfying 
$(\upsilon_1\mult \delta(\alpha-1)^r)\geql \varepsilon_2=\mi{reduced}(\bigmult_{i=0}^n \langle l_i\rangle^{r_i})\in \mi{clo}$;
$\mi{atoms}(\upsilon_1)\cup \mi{qatoms}(\upsilon_1)\cup \mi{atoms}(\delta(\alpha-1))\cup \mi{qatoms}(\delta(\alpha-1))\cup \mi{atoms}(\varepsilon_2)\cup \mi{qatoms}(\varepsilon_2)\subseteq 
 \mi{atoms}(\mi{reduced}(\bigmult_{i=0}^n \langle l_i\rangle^{r_i}))\cup \mi{qatoms}(\mi{reduced}(\bigmult_{i=0}^n \langle l_i\rangle^{r_i}))\underset{\text{(\ref{eq7g})}}{\subseteq}
 \mi{atoms}(\bigmult_{i=0}^n \langle l_i\rangle^{r_i})\cup \mi{qatoms}(\bigmult_{i=0}^n \langle l_i\rangle^{r_i})=
 \mi{atoms}(l_0,\dots,l_n)\cup \mi{qatoms}(l_0,\dots,l_n)$,
$\{\gz\gle a \,|\, a\in \mi{atoms}(\upsilon_1)\cup \mi{qatoms}(\upsilon_1)\cup \mi{atoms}(\delta(\alpha-1))\cup \mi{qatoms}(\delta(\alpha-1))\cup \mi{atoms}(\varepsilon_2)\cup \mi{qatoms}(\varepsilon_2)\}\subseteq 
 \{\gz\gle a \,|\, a\in \mi{atoms}(l_0,\dots,l_n)\cup \mi{qatoms}(l_0,\dots,l_n)\}\subseteq \mbb{S}$,
$\gz\gle \delta(\alpha-1)\in \mbb{S}$;
$\mi{tcons}(\upsilon_1\mult \delta(\alpha-1)^r)\cap \mi{tcons}(\varepsilon_2)=
 (\mi{tcons}(\upsilon_1\mult \delta(\alpha-1)^r)\cap \overline{C}_{\mc L})\cap (\mi{tcons}(\varepsilon_2)\cap (\{\gu\}\cup \overline{C}_{\mc L}))=
 (\mi{tcons}(\upsilon_1\mult \delta(\alpha-1)^r)\cap \overline{C}_{\mc L})\cap (\mi{tcons}(\varepsilon_2)\cap \overline{C}_{\mc L})$,
$(\mi{atoms}(\upsilon_1\mult \delta(\alpha-1)^r)\cup \mi{tcons}(\upsilon_1\mult \delta(\alpha-1)^r)\cup \mi{qatoms}(\upsilon_1\mult \delta(\alpha-1)^r)\cap 
 (\mi{atoms}(\varepsilon_2)\cup \mi{tcons}(\varepsilon_2)\cup \mi{qatoms}(\varepsilon_2))=
 (\mi{atoms}(\upsilon_1\mult \delta(\alpha-1)^r)\cup (\mi{tcons}(\upsilon_1\mult \delta(\alpha-1)^r)\cap \overline{C}_{\mc L})\cup \mi{qatoms}(\upsilon_1\mult \delta(\alpha-1)^r))\cap 
 (\mi{atoms}(\varepsilon_2)\cup (\mi{tcons}(\varepsilon_2)\cap \overline{C}_{\mc L})\cup \mi{qatoms}(\varepsilon_2))\overset{\text{(\ref{eq8aaa})}}{=\!\!=} \emptyset$,
$\delta(\alpha-1)\in \mi{atoms}(\upsilon_1\mult \delta(\alpha-1)^r)\cup \mi{qatoms}(\upsilon_1\mult \delta(\alpha-1)^r)\not\subseteq \mi{tcons}(S)\cap \overline{C}_{\mc L}$,
$\upsilon_1\mult \delta(\alpha-1)^r\not\in \mi{GConj}_{\mi{tcons}(S)\cap \overline{C}_{\mc L}}^{\mc L}$;
by (\ref{eq8l}b) for $\upsilon_1\mult \delta(\alpha-1)^r$ and $\varepsilon_2$, either $(\upsilon_1\mult \delta(\alpha-1)^r)\gleq \varepsilon_2\in \mbb{S}$ or $\varepsilon_2\gle (\upsilon_1\mult \delta(\alpha-1)^r)\in \mbb{S}$; 
${\mc A}^\gu=\mi{atoms}(\mbb{S})\cup \{\gu\}\cup (\mi{tcons}(\mbb{S})\cap \overline{C}_{\mc L})\cup \mi{qatoms}(\mbb{S})\subseteq
             \mi{GAtom}_{{\mc L}\cup \tilde{\mbb{W}}^*}\cup \{\gu\}\cup \overline{C}_{\mc L}\cup \mi{GQAtom}_{{\mc L}\cup \tilde{\mbb{W}}^*}$,
$(\upsilon_1\mult \delta(\alpha-1)^r)\gleq \varepsilon_2, \varepsilon_2\gle (\upsilon_1\mult \delta(\alpha-1)^r)\in \mi{GOrdLit}_{{\mc A}^\gu}^{{\mc L}\cup \tilde{\mbb{W}}^*}\subseteq
                                                                                                                    \mi{GOrdLit}_{\mi{GAtom}_{{\mc L}\cup \tilde{\mbb{W}}^*}\cup \{\gu\}\cup \overline{C}_{\mc L}\cup \mi{GQAtom}_{{\mc L}\cup \tilde{\mbb{W}}^*}}^{{\mc L}\cup \tilde{\mbb{W}}^*}$;
either $(\upsilon_1\mult \delta(\alpha-1)^r)\gleq \varepsilon_2\in \mbb{S}$;
either $\varepsilon_2=\gu$, 
$\|\varepsilon_1\|^{{\mc V}_\alpha}=\|\upsilon_1\mult \delta(\alpha-1)^r\|^{{\mc V}_\alpha}\leq \|\varepsilon_2\|^{{\mc V}_\alpha}={{\mc V}_\alpha}(\gu)=1$;
or $\varepsilon_2\in \mi{GConj}_{{\mc A}^\gu}^{{\mc L}\cup \tilde{\mbb{W}}^*}$,
$\upsilon_1\mult \delta(\alpha-1)^r, \varepsilon_2\not\in \{\gz,\gu\}$,
$\varepsilon_2\not\sqsubseteq \upsilon_1\mult \delta(\alpha-1)^r$;
$(\upsilon_1\mult \delta(\alpha-1)^r)\gleq \varepsilon_2$ is not a contradiction or a tautology;
$\{(\upsilon_1\mult \delta(\alpha-1)^r)\gleq \varepsilon_2\}\subseteq \mbb{S}$ is guarded with respect to $\mbb{S}$;
$(\upsilon_1\mult \delta(\alpha-1)^r)\gleq \varepsilon_2\in \langle \mbb{S}\rangle$,
$(\upsilon_1\mult \delta(\alpha-1)^r)\gleq \varepsilon_2\overset{\text{(\ref{eq7ggg})}}{=\!\!=} \mi{reduced}((\upsilon_1\mult \delta(\alpha-1)^r)\gleq \varepsilon_2)\in \mi{clo}$;
we get from Case 2.10.1.1.2 that $\|\varepsilon_1\|^{{\mc V}_\alpha}=\|\upsilon_1\mult \delta(\alpha-1)^r\|^{{\mc V}_\alpha}\leq \|\varepsilon_2\|^{{\mc V}_\alpha}$; 
$\|\varepsilon_1\|^{{\mc V}_\alpha}=\|\upsilon_1\mult \delta(\alpha-1)^r\|^{{\mc V}_\alpha}\leq \|\varepsilon_2\|^{{\mc V}_\alpha}$;
or $\varepsilon_2\gle (\upsilon_1\mult \delta(\alpha-1)^r)\in \mbb{S}$;
there does not exist a contradiction of $\mbb{S}$;
$\gu\gle (\upsilon_1\mult \delta(\alpha-1)^r)$ is a contradiction;
$\gu\gle (\upsilon_1\mult \delta(\alpha-1)^r)\not\in \mbb{S}$,
$\upsilon_1\mult \delta(\alpha-1)^r, \varepsilon_2\not\in \{\gz,\gu\}$,
$\varepsilon_2\not\sqsubseteq \upsilon_1\mult \delta(\alpha-1)^r$;
$\varepsilon_2\gle (\upsilon_1\mult \delta(\alpha-1)^r)$ is not a contradiction or a tautology;
$\{\varepsilon_2\gle (\upsilon_1\mult \delta(\alpha-1)^r)\}\subseteq \mbb{S}$ is guarded with respect to $\mbb{S}$;
$\varepsilon_2\gle (\upsilon_1\mult \delta(\alpha-1)^r)\in \langle \mbb{S}\rangle$,
$\varepsilon_2\gle (\upsilon_1\mult \delta(\alpha-1)^r)\overset{\text{(\ref{eq7ggg})}}{=\!\!=} \mi{reduced}(\varepsilon_2\gle (\upsilon_1\mult \delta(\alpha-1)^r))\in \mi{clo}$,
\begin{alignat*}{1}
& \mi{reduced}(((\upsilon_1\mult \delta(\alpha-1)^r)\geql \varepsilon_2)\mult (\varepsilon_2\gle (\upsilon_1\mult \delta(\alpha-1)^r)))= \\
& \mi{reduced}((\upsilon_1\mult \delta(\alpha-1)^r\mult \varepsilon_2)\gle (\upsilon_1\mult \delta(\alpha-1)^r\mult \varepsilon_2))= \\
& \gu\gle \gu\underset{\text{(\ref{eq8c})}}{\in} \mi{clo},
\end{alignat*}
$\{\gz,\gu\}\subseteq {\mc A}$;
$\gu\gle \gu\in \mi{GLit}_{\mc A}^{{\mc L}\cup \tilde{\mbb{W}}^*}$ is a contradiction;
$\gu\gle \gu\underset{\text{(\ref{eq8a})}}{\not\in} \mi{clo}$, which is a contradiction;
$\|\varepsilon_1\|^{{\mc V}_\alpha}=\|\upsilon_1\mult \delta(\alpha-1)^r\|^{{\mc V}_\alpha}\leq \|\varepsilon_2\|^{{\mc V}_\alpha}$;
by (\ref{eq8l}b) for $\varepsilon_2$ and $\upsilon_1\mult \delta(\alpha-1)^r$, either $\varepsilon_2\gleq (\upsilon_1\mult \delta(\alpha-1)^r)\in \mbb{S}$ or $(\upsilon_1\mult \delta(\alpha-1)^r)\gle \varepsilon_2\in \mbb{S}$; 
$\varepsilon_2\gleq (\upsilon_1\mult \delta(\alpha-1)^r), (\upsilon_1\mult \delta(\alpha-1)^r)\gle \varepsilon_2\in \mi{GOrdLit}_{{\mc A}^\gu}^{{\mc L}\cup \tilde{\mbb{W}}^*}\subseteq
                                                                                                                    \mi{GOrdLit}_{\mi{GAtom}_{{\mc L}\cup \tilde{\mbb{W}}^*}\cup \{\gu\}\cup \overline{C}_{\mc L}\cup \mi{GQAtom}_{{\mc L}\cup \tilde{\mbb{W}}^*}}^{{\mc L}\cup \tilde{\mbb{W}}^*}$;
either $\varepsilon_2\gleq (\upsilon_1\mult \delta(\alpha-1)^r)\in \mbb{S}$,
$\upsilon_1\mult \delta(\alpha-1)^r\not\in \{\gz,\gu\}$,
$\varepsilon_2\neq \gz$,
$\upsilon_1\mult \delta(\alpha-1)^r\not\sqsubseteq \varepsilon_2$;
$\varepsilon_2\gleq (\upsilon_1\mult \delta(\alpha-1)^r)$ is not a contradiction or a tautology;
$\{\varepsilon_2\gleq (\upsilon_1\mult \delta(\alpha-1)^r)\}\subseteq \mbb{S}$ is guarded with respect to $\mbb{S}$;
$\varepsilon_2\gleq (\upsilon_1\mult \delta(\alpha-1)^r)\in \langle \mbb{S}\rangle$,
$\varepsilon_2\gleq (\upsilon_1\mult \delta(\alpha-1)^r)\overset{\text{(\ref{eq7ggg})}}{=\!\!=} \mi{reduced}(\varepsilon_2\gleq (\upsilon_1\mult \delta(\alpha-1)^r))\in \mi{clo}$;
we get from Case 2.10.1.2.2 for $\varepsilon_2$, $\varepsilon_1$, and $\upsilon_1$ that $\|\varepsilon_2\|^{{\mc V}_\alpha}\leq \|\varepsilon_1\|^{{\mc V}_\alpha}=\|\upsilon_1\mult \delta(\alpha-1)^r\|^{{\mc V}_\alpha}$; 
or $(\upsilon_1\mult \delta(\alpha-1)^r)\gle \varepsilon_2\in \mbb{S}$,
$\upsilon_1\mult \delta(\alpha-1)^r\not\in \{\gz,\gu\}$,
$\varepsilon_2\neq \gz$,
$\upsilon_1\mult \delta(\alpha-1)^r\not\sqsubseteq \varepsilon_2$;
$(\upsilon_1\mult \delta(\alpha-1)^r)\gle \varepsilon_2$ is not a contradiction or a tautology;
$\{(\upsilon_1\mult \delta(\alpha-1)^r)\gle \varepsilon_2\}\subseteq \mbb{S}$ is guarded with respect to $\mbb{S}$;
$(\upsilon_1\mult \delta(\alpha-1)^r)\gle \varepsilon_2\in \langle \mbb{S}\rangle$,
$(\upsilon_1\mult \delta(\alpha-1)^r)\gle \varepsilon_2\overset{\text{(\ref{eq7ggg})}}{=\!\!=} \mi{reduced}((\upsilon_1\mult \delta(\alpha-1)^r)\gle \varepsilon_2)\in \mi{clo}$,
$\varepsilon_2\geql (\upsilon_1\mult \delta(\alpha-1)^r)\underset{\text{(\ref{eq8b})}}{\in} \mi{clo}$,
\begin{alignat*}{1}
& \mi{reduced}((\varepsilon_2\geql (\upsilon_1\mult \delta(\alpha-1)^r))\mult ((\upsilon_1\mult \delta(\alpha-1)^r)\gle \varepsilon_2))= \\
& \mi{reduced}((\upsilon_1\mult \delta(\alpha-1)^r\mult \varepsilon_2)\gle (\upsilon_1\mult \delta(\alpha-1)^r\mult \varepsilon_2))= \\
& \gu\gle \gu\underset{\text{(\ref{eq8c})}}{\in} \mi{clo},
\end{alignat*}
$\{\gz,\gu\}\subseteq {\mc A}$;
$\gu\gle \gu\in \mi{GLit}_{\mc A}^{{\mc L}\cup \tilde{\mbb{W}}^*}$ is a contradiction;
$\gu\gle \gu\underset{\text{(\ref{eq8a})}}{\not\in} \mi{clo}$, which is a contradiction;
$\|\varepsilon_2\|^{{\mc V}_\alpha}\leq \|\varepsilon_1\|^{{\mc V}_\alpha}=\|\upsilon_1\mult \delta(\alpha-1)^r\|^{{\mc V}_\alpha}$,
$\|\varepsilon_1\|^{{\mc V}_\alpha}=\|\upsilon_1\mult \delta(\alpha-1)^r\|^{{\mc V}_\alpha}=\|\varepsilon_2\|^{{\mc V}_\alpha}$;
(c) holds.

Case 2.10.1.1.2:
$\diamond=\gleq$.
Then $\varepsilon_1\diamond \varepsilon_2=\varepsilon_1\gleq \varepsilon_2=(\upsilon_1\mult \delta(\alpha-1)^r)\gleq \varepsilon_2\in \mi{clo}$ and
$\mi{atoms}(\upsilon_1)\cup \mi{qatoms}(\upsilon_1), \mi{atoms}(\varepsilon_2)\cup \mi{qatoms}(\varepsilon_2)\subseteq \mi{dom}({\mc V}_{\alpha-1})$.
We get two cases for $\|\upsilon_1\|^{{\mc V}_{\alpha-1}}$ and $\|\varepsilon_2\|^{{\mc V}_{\alpha-1}}$.

Case 2.10.1.1.2.1:
$\|\upsilon_1\|^{{\mc V}_{\alpha-1}}\leq \|\varepsilon_2\|^{{\mc V}_{\alpha-1}}$.
Then $\mi{atoms}(\varepsilon_1)\cup \mi{qatoms}(\varepsilon_1)\subseteq \mi{dom}({\mc V}_\alpha)$,
$\mi{atoms}(\upsilon_1)\cup \mi{qatoms}(\upsilon_1),\linebreak[4] \mi{atoms}(\varepsilon_2)\cup \mi{qatoms}(\varepsilon_2)\subseteq \mi{dom}({\mc V}_{\alpha-1})\subseteq \mi{dom}({\mc V}_\alpha)$,
\begin{alignat*}{1}
& \|\varepsilon_1\|^{{\mc V}_\alpha}=\|\upsilon_1\mult \delta(\alpha-1)^r\|^{{\mc V}_\alpha}=
  \|\upsilon_1\|^{{\mc V}_\alpha}\fswedge {\mc V}_\alpha(\delta(\alpha-1))^r\overset{\text{(b)}}{=\!\!=}
  \|\upsilon_1\|^{{\mc V}_{\alpha-1}}\fswedge {\mc V}_\alpha(\delta(\alpha-1))^r\leq \\
& \|\upsilon_1\|^{{\mc V}_{\alpha-1}}\leq \|\varepsilon_2\|^{{\mc V}_{\alpha-1}}\overset{\text{(b)}}{=\!\!=} \|\varepsilon_2\|^{{\mc V}_\alpha};
\end{alignat*}
(d) holds.

Case 2.10.1.1.2.2:
$\|\varepsilon_2\|^{{\mc V}_{\alpha-1}}<\|\upsilon_1\|^{{\mc V}_{\alpha-1}}\leq {\mc V}_{\alpha-1}(\gu)=1$.
Then $(\upsilon_1\mult \delta(\alpha-1)^r)\gleq \varepsilon_2\in \mi{clo}$,
$\mi{atoms}(\upsilon_1)\cup \mi{qatoms}(\upsilon_1), \mi{atoms}(\varepsilon_2)\cup \mi{qatoms}(\varepsilon_2)\subseteq \mi{dom}({\mc V}_{\alpha-1})$,
$\varepsilon_2\neq \gu$,
$\varepsilon_2\in \mi{GConj}_{{\mc A}^\gu}^{{\mc L}\cup \tilde{\mbb{W}}^*}$,
$\mi{atoms}(\varepsilon_2)\cup \mi{tcons}(\varepsilon_2)\cup \mi{qatoms}(\varepsilon_2)\subseteq {\mc A}^\gu=\mi{atoms}(\mbb{S})\cup \{\gu\}\cup (\mi{tcons}(\mbb{S})\cap \overline{C}_{\mc L})\cup \mi{qatoms}(\mbb{S})$,
$\mi{tcons}(\varepsilon_2)\subseteq \mi{tcons}(\mbb{S})\cap \overline{C}_{\mc L}\subseteq \mi{dom}({\mc V}_{\alpha-1})$, 
$\mi{atoms}(\varepsilon_2)\cup \mi{tcons}(\varepsilon_2)\cup \mi{qatoms}(\varepsilon_2)\subseteq \mi{atoms}(\mbb{S})\cup (\mi{tcons}(\mbb{S})\cap \overline{C}_{\mc L})\cup \mi{qatoms}(\mbb{S})$;
there exist $\{l_0,\dots,l_n\}\subseteq \mbb{S}$ being guarded with respect to $\mbb{S}$,
$\langle l_0\rangle,\dots,\langle l_n\rangle\in \langle \mbb{S}\rangle$, $r_0,\dots,r_n\in \mbb{Q}^+$ satisfying 
$(\upsilon_1\mult \delta(\alpha-1)^r)\gleq \varepsilon_2=\mi{reduced}(\bigmult_{i=0}^n \langle l_i\rangle^{r_i})\in \mi{clo}$;
$\delta(\alpha-1)\in \mi{atoms}(\mbb{S})\cup \mi{qatoms}(\mbb{S})$,
$\mi{atoms}(\delta(\alpha-1))\cup \mi{qatoms}(\delta(\alpha-1))\cup \mi{atoms}(\varepsilon_2)\cup \mi{qatoms}(\varepsilon_2)\subseteq 
 \mi{atoms}(\mi{reduced}(\bigmult_{i=0}^n \langle l_i\rangle^{r_i}))\cup \mi{qatoms}(\mi{reduced}(\bigmult_{i=0}^n \langle l_i\rangle^{r_i}))\underset{\text{(\ref{eq7g})}}{\subseteq}
 \mi{atoms}(\bigmult_{i=0}^n \langle l_i\rangle^{r_i})\cup \mi{qatoms}(\bigmult_{i=0}^n \langle l_i\rangle^{r_i})=
 \mi{atoms}(l_0,\dots,l_n)\cup \mi{qatoms}(l_0,\dots,l_n)$,
$\{\gz\gle a \,|\, a\in \mi{atoms}(\delta(\alpha-1))\cup \mi{qatoms}(\delta(\alpha-1))\cup \mi{atoms}(\varepsilon_2)\cup \mi{qatoms}(\varepsilon_2)\}\subseteq 
 \{\gz\gle a \,|\, a\in \mi{atoms}(l_0,\dots,l_n)\cup \mi{qatoms}(l_0,\dots,l_n)\}\subseteq \mbb{S}$,
$\gz\gle \delta(\alpha-1)\in \mbb{S}$;
for all $c\in \mi{tcons}(\varepsilon_2)\subseteq \mi{tcons}(\mbb{S})\cap \overline{C}_{\mc L})\subseteq \mi{dom}({\mc V}_{\alpha-1})$,
${\mc V}_{\alpha-1}(c)=\underline{c}\in C_{\mc L}\subseteq (0,1)$;
for all $a\in \mi{atoms}(\varepsilon_2)\cup \mi{qatoms}(\varepsilon_2)\subseteq \mi{dom}({\mc V}_{\alpha-1})$,
$\gz\gle a\in \mbb{S}$, 
$\gz\gle a\in \langle \mbb{S}\rangle$,
$\mi{dom}({\mc V}_{\alpha-1})=\mi{tcons}(\mbb{S})\cup \delta[\alpha-1]$,
$a\in \delta[\alpha-1]$;
by the induction hypothesis for $\alpha-1$, ${\mc V}_{\alpha-1}(a)\underset{\text{(g)}}{\in} (0,1]$;
$\|\upsilon_1\|^{{\mc V}_{\alpha-1}}\in (0,1]$,
$\|\varepsilon_2\|^{{\mc V}_{\alpha-1}}, \left(\frac{\|\varepsilon_2\|^{{\mc V}_{\alpha-1}}}
                                                    {\|\upsilon_1\|^{{\mc V}_{\alpha-1}}}\right)^{\frac{1}{r}}\in (0,1)$;
there exists $a^*\in \mi{atoms}(\varepsilon_2)\cup \mi{tcons}(\varepsilon_2)\cup \mi{qatoms}(\varepsilon_2)\subseteq 
                     \mi{dom}({\mc V}_{\alpha-1})\cap (\mi{atoms}(\mbb{S})\cup (\mi{tcons}(\mbb{S})\cap \overline{C}_{\mc L})\cup \mi{qatoms}(\mbb{S}))$ satisfying ${\mc V}_{\alpha-1}(a^*)\in (0,1)$;
there exists $v_a^*\in \mbb{R}^+$ satisfying $\left(\frac{\|\varepsilon_2\|^{{\mc V}_{\alpha-1}}}
                                                         {\|\upsilon_1\|^{{\mc V}_{\alpha-1}}}\right)^{\frac{1}{r}}={\mc V}_{\alpha-1}(a^*)^{v_a^*}\in (0,1)$;
$\mbb{E}_{\alpha-1}=\emptyset$.
We get two cases for $\bigfwedge \mbb{UE}_{\alpha-1}\underset{\text{(\ref{eq8j}b)}}{\in} [0,1]$ and $\left(\frac{\|\varepsilon_2\|^{{\mc V}_{\alpha-1}}}
                                                                                                                {\|\upsilon_1\|^{{\mc V}_{\alpha-1}}}\right)^{\frac{1}{r}}\in (0,1)$.

Case 2.10.1.1.2.2.1:
$\bigfwedge \mbb{UE}_{\alpha-1}\leq \left(\frac{\|\varepsilon_2\|^{{\mc V}_{\alpha-1}}}
                                               {\|\upsilon_1\|^{{\mc V}_{\alpha-1}}}\right)^{\frac{1}{r}}$.
Then $\mbb{E}_{\alpha-1}=\emptyset$,
$\mi{atoms}(\varepsilon_1)\cup \mi{qatoms}(\varepsilon_1)\subseteq \mi{dom}({\mc V}_\alpha)$,
$\mi{atoms}(\upsilon_1)\cup \mi{qatoms}(\upsilon_1), \mi{atoms}(\varepsilon_2)\cup \mi{qatoms}(\varepsilon_2)\subseteq \mi{dom}({\mc V}_{\alpha-1})\subseteq \mi{dom}({\mc V}_\alpha)$,
$\|\upsilon_1\|^{{\mc V}_{\alpha-1}}\in (0,1]$,
\begin{alignat*}{1}
& {\mc V}_\alpha(\delta(\alpha-1))=\sigma_{\alpha-1}\underset{\text{(\ref{eq8j}b)}}{\leq} \bigfwedge \mbb{UE}_{\alpha-1}\leq \left(\frac{\|\varepsilon_2\|^{{\mc V}_{\alpha-1}}}
                                                                                                                                        {\|\upsilon_1\|^{{\mc V}_{\alpha-1}}}\right)^{\frac{1}{r}}, \\[1mm]
& \|\varepsilon_1\|^{{\mc V}_\alpha}=\|\upsilon_1\mult \delta(\alpha-1)^r\|^{{\mc V}_\alpha}=
  \|\upsilon_1\|^{{\mc V}_\alpha}\fswedge {\mc V}_\alpha(\delta(\alpha-1))^r\overset{\text{(b)}}{=\!\!=}
  \|\upsilon_1\|^{{\mc V}_{\alpha-1}}\fswedge {\mc V}_\alpha(\delta(\alpha-1))^r\leq \\
& \|\upsilon_1\|^{{\mc V}_{\alpha-1}}\fswedge \left(\frac{\|\varepsilon_2\|^{{\mc V}_{\alpha-1}}}
                                                         {\|\upsilon_1\|^{{\mc V}_{\alpha-1}}}\right)^{\frac{r}{r}}=
  \|\upsilon_1\|^{{\mc V}_{\alpha-1}}\fswedge \frac{\|\varepsilon_2\|^{{\mc V}_{\alpha-1}}}
                                                   {\|\upsilon_1\|^{{\mc V}_{\alpha-1}}}=
  \|\varepsilon_2\|^{{\mc V}_{\alpha-1}}\overset{\text{(b)}}{=\!\!=} \|\varepsilon_2\|^{{\mc V}_\alpha};
\end{alignat*}
(d) holds.

Case 2.10.1.1.2.2.2:
$\left(\frac{\|\varepsilon_2\|^{{\mc V}_{\alpha-1}}}
            {\|\upsilon_1\|^{{\mc V}_{\alpha-1}}}\right)^{\frac{1}{r}}<\bigfwedge \mbb{UE}_{\alpha-1}$.
Then $\bigfwedge \mbb{UE}_{\alpha-1}\in [0,1]$,
$\left(\frac{\|\varepsilon_2\|^{{\mc V}_{\alpha-1}}}
            {\|\upsilon_1\|^{{\mc V}_{\alpha-1}}}\right)^{\frac{1}{r}}\in (0,1)$,
$\bigfwedge \mbb{UE}_{\alpha-1}\in (0,1]$,
$a^*\in \mi{atoms}(\varepsilon_2)\cup \mi{tcons}(\varepsilon_2)\cup \mi{qatoms}(\varepsilon_2)\subseteq 
        \mi{dom}({\mc V}_{\alpha-1})\cap (\mi{atoms}(\mbb{S})\cup (\mi{tcons}(\mbb{S})\cap \overline{C}_{\mc L})\cup \mi{qatoms}(\mbb{S}))$,
${\mc V}_{\alpha-1}(a^*)\in (0,1)$;
there exists $w_a^*\in \mbb{R}_0^+$ satisfying $\bigfwedge \mbb{UE}_{\alpha-1}={\mc V}_{\alpha-1}(a^*)^{w_a^*}\in (0,1]$;
$\mi{atoms}(\upsilon_1)\cup \mi{qatoms}(\upsilon_1)\subseteq \mi{dom}({\mc V}_{\alpha-1})$,
$\|\upsilon_1\|^{{\mc V}_{\alpha-1}}\in (0,1]$,
\begin{equation*}
\left(\frac{\|\varepsilon_2\|^{{\mc V}_{\alpha-1}}}
           {\|\upsilon_1\|^{{\mc V}_{\alpha-1}}}\right)^{\frac{1}{r}}={\mc V}_{\alpha-1}(a^*)^{v_a^*}<\bigfwedge \mbb{UE}_{\alpha-1}={\mc V}_{\alpha-1}(a^*)^{w_a^*},
\end{equation*}
$v_a^*\in \mbb{R}^+$,
$w_a^*<v_a^*$;
there exists $q_a^*\in \mbb{Q}^+$ satisfying $w_a^*<q_a^*<v_a^*$;
$(a^*)^{q_a^*}\in \mi{GConj}_{{\mc A}^\gu}^{{\mc L}\cup \tilde{\mbb{W}}^*}$,
$\mi{atoms}((a^*)^{q_a^*})\cup \mi{qatoms}((a^*)^{q_a^*})=\mi{atoms}(a^*)\cup \mi{qatoms}(a^*)\subseteq \{a^*\}\subseteq \mi{dom}({\mc V}_{\alpha-1})$,
$\delta(\alpha-1)\in \mi{atoms}(\mbb{S})\cup \mi{qatoms}(\mbb{S})$,
$\delta(\alpha-1)\in \mi{GConj}_{{\mc A}^\gu}^{{\mc L}\cup \tilde{\mbb{W}}^*}$,
$\delta(\alpha-1)\not\in \mi{dom}({\mc V}_{\alpha-1})\supseteq \mi{atoms}(a^*)\cup \mi{qatoms}(a^*)$,
$\delta(\alpha-1)\neq a^*$,
$(\mi{atoms}(\delta(\alpha-1))\cup \mi{tcons}(\delta(\alpha-1))\cup \mi{qatoms}(\delta(\alpha-1)))\cap (\mi{atoms}((a^*)^{q_a^*})\cup \mi{tcons}((a^*)^{q_a^*})\cup \mi{qatoms}((a^*)^{q_a^*}))=
 \{\delta(\alpha-1)\}\cap \{a^*\}=\emptyset$,
$\delta(\alpha-1)\not\in \mi{tcons}(S)\cap \overline{C}_{\mc L}$,
$\delta(\alpha-1)\not\in \mi{GConj}_{\mi{tcons}(S)\cap \overline{C}_{\mc L}}^{\mc L}$;
by (\ref{eq8l}b) for $\delta(\alpha-1)$ and $(a^*)^{q_a^*}$, either $\delta(\alpha-1)\gleq (a^*)^{q_a^*}\in \mbb{S}$ or $(a^*)^{q_a^*}\gle \delta(\alpha-1)\in \mbb{S}$;
${\mc A}^\gu=\mi{atoms}(\mbb{S})\cup \{\gu\}\cup (\mi{tcons}(\mbb{S})\cap \overline{C}_{\mc L})\cup \mi{qatoms}(\mbb{S})\subseteq
             \mi{GAtom}_{{\mc L}\cup \tilde{\mbb{W}}^*}\cup \{\gu\}\cup \overline{C}_{\mc L}\cup \mi{GQAtom}_{{\mc L}\cup \tilde{\mbb{W}}^*}$,
$\delta(\alpha-1)\gleq (a^*)^{q_a^*}, (a^*)^{q_a^*}\gle \delta(\alpha-1)\in \mi{GOrdLit}_{{\mc A}^\gu}^{{\mc L}\cup \tilde{\mbb{W}}^*}\subseteq
                                                                            \mi{GOrdLit}_{\mi{GAtom}_{{\mc L}\cup \tilde{\mbb{W}}^*}\cup \{\gu\}\cup \overline{C}_{\mc L}\cup \mi{GQAtom}_{{\mc L}\cup \tilde{\mbb{W}}^*}}^{{\mc L}\cup \tilde{\mbb{W}}^*}$,
$\delta(\alpha-1), (a^*)^{q_a^*}\not\in \{\gz,\gu\}$,
$(a^*)^{q_a^*}\not\sqsubseteq \delta(\alpha-1)$;
$\delta(\alpha-1)\gleq (a^*)^{q_a^*}$ and $(a^*)^{q_a^*}\gle \delta(\alpha-1)$ are not contradictions and tautologies;
$\gz\gle \delta(\alpha-1)\in \mbb{S}$,
$\{\gz\gle a \,|\, a\in \mi{atoms}(\varepsilon_2)\cup \mi{qatoms}(\varepsilon_2)\}\subseteq \mbb{S}$;
if $a^*\in \mi{atoms}(\varepsilon_2)\cup \mi{qatoms}(\varepsilon_2)$, $\gz\gle a^*\in \mbb{S}$;
either $\{\delta(\alpha-1)\gleq (a^*)^{q_a^*}\}\subseteq \mbb{S}$ is guarded with respect to $\mbb{S}$,
or $\{(a^*)^{q_a^*}\gle \delta(\alpha-1)\}\subseteq \mbb{S}$ is guarded with respect to $\mbb{S}$;
either $\delta(\alpha-1)\gleq (a^*)^{q_a^*}\in \langle \mbb{S}\rangle$ or $(a^*)^{q_a^*}\gle \delta(\alpha-1)\in \langle \mbb{S}\rangle$,
either $\delta(\alpha-1)\gleq (a^*)^{q_a^*}=\mi{reduced}(\delta(\alpha-1)\gleq (a^*)^{q_a^*})\in \mi{clo}$
or $(a^*)^{q_a^*}\gle \delta(\alpha-1)=\mi{reduced}((a^*)^{q_a^*}\gle \delta(\alpha-1))\in \mi{clo}$.
We get two cases for $\delta(\alpha-1)\gleq (a^*)^{q_a^*}$ and $(a^*)^{q_a^*}\gle \delta(\alpha-1)$.

Case 2.10.1.1.2.2.2.1:
$\delta(\alpha-1)\gleq (a^*)^{q_a^*}\in \mi{clo}$.
Then $\mi{atoms}((a^*)^{q_a^*})\cup \mi{qatoms}((a^*)^{q_a^*})\subseteq \mi{dom}({\mc V}_{\alpha-1})$,
$\bigfwedge \mbb{UE}_{\alpha-1}={\mc V}_{\alpha-1}(a^*)^{w_a^*}\leq \|(a^*)^{q_a^*}\|^{{\mc V}_{\alpha-1}}={\mc V}_{\alpha-1}(a^*)^{q_a^*}\in \mbb{UE}_{\alpha-1}$,
${\mc V}_{\alpha-1}(a^*)\in (0,1)$,
$q_a^*\leq w_a^*$, which is a contradiction with $w_a^*<q_a^*$.

Case 2.10.1.1.2.2.2.2:
$(a^*)^{q_a^*}\gle \delta(\alpha-1)\in \mi{clo}$.
Then $(\upsilon_1\mult \delta(\alpha-1)^r)\gleq \varepsilon_2\in \mi{clo}$,
$((\upsilon_1\mult \delta(\alpha-1)^r)\gleq \varepsilon_2)^{\frac{1}{r}}=(\upsilon_1^{\frac{1}{r}}\mult \delta(\alpha-1)^{\frac{r}{r}})\gleq \varepsilon_2^{\frac{1}{r}}=
 (\upsilon_1^{\frac{1}{r}}\mult \delta(\alpha-1))\gleq \varepsilon_2^{\frac{1}{r}}\underset{\text{(\ref{eq8d})}}{\in} \mi{clo}$,
\begin{alignat*}{1}
& \mi{reduced}(((\upsilon_1^{\frac{1}{r}}\mult \delta(\alpha-1))\gleq \varepsilon_2^{\frac{1}{r}})\mult ((a^*)^{q_a^*}\gle \delta(\alpha-1)))= \\
& \mi{reduced}((\upsilon_1^{\frac{1}{r}}\mult (a^*)^{q_a^*}\mult \delta(\alpha-1))\gle (\varepsilon_2^{\frac{1}{r}}\mult \delta(\alpha-1)))\overset{\text{(\ref{eq7h})}}{=\!\!=} \\
& \mi{reduced}((\upsilon_1^{\frac{1}{r}}\mult (a^*)^{q_a^*})\gle \varepsilon_2^{\frac{1}{r}})= \\
& \mi{reduced}^-((\upsilon_1^{\frac{1}{r}}\mult (a^*)^{q_a^*})\gle \varepsilon_2^{\frac{1}{r}})\gle
  \mi{reduced}^+((\upsilon_1^{\frac{1}{r}}\mult (a^*)^{q_a^*})\gle \varepsilon_2^{\frac{1}{r}})\underset{\text{(\ref{eq8c})}}{\in} \mi{clo},
\end{alignat*}
$\mi{atoms}(\upsilon_1)\cup \mi{qatoms}(\upsilon_1), \mi{atoms}(a^*)\cup \mi{qatoms}(a^*)\subseteq \mi{dom}({\mc V}_{\alpha-1})$,
$\mi{atoms}(\mi{reduced}^-((\upsilon_1^{\frac{1}{r}}\mult (a^*)^{q_a^*})\gle \varepsilon_2^{\frac{1}{r}}))\cup\linebreak[4] 
 \mi{qatoms}(\mi{reduced}^-((\upsilon_1^{\frac{1}{r}}\mult (a^*)^{q_a^*})\gle \varepsilon_2^{\frac{1}{r}}))\underset{\text{(\ref{eq7a})}}{\subseteq}
 \mi{atoms}(\upsilon_1^{\frac{1}{r}}\mult (a^*)^{q_a^*})\cup \mi{qatoms}(\upsilon_1^{\frac{1}{r}}\mult (a^*)^{q_a^*})=
 \mi{atoms}(\upsilon_1)\cup \mi{qatoms}(\upsilon_1)\cup \mi{atoms}(a^*)\cup \mi{qatoms}(a^*)\subseteq \mi{dom}({\mc V}_{\alpha-1})$,
$\mi{atoms}(\mi{reduced}^+((\upsilon_1^{\frac{1}{r}}\mult (a^*)^{q_a^*})\gle \varepsilon_2^{\frac{1}{r}}))\cup
 \mi{qatoms}(\mi{reduced}^+((\upsilon_1^{\frac{1}{r}}\mult (a^*)^{q_a^*})\gle \varepsilon_2^{\frac{1}{r}}))\underset{\text{(\ref{eq7b})}}{\subseteq}
 \mi{atoms}(\varepsilon_2^{\frac{1}{r}})\cup \mi{qatoms}(\varepsilon_2^{\frac{1}{r}})=\mi{atoms}(\varepsilon_2)\cup \mi{qatoms}(\varepsilon_2)\subseteq \mi{dom}({\mc V}_{\alpha-1})$;
by the induction hypothesis for $\alpha-1$, 
$\|\mi{reduced}^-((\upsilon_1^{\frac{1}{r}}\mult (a^*)^{q_a^*})\gle \varepsilon_2^{\frac{1}{r}})\|^{{\mc V}_{\alpha-1}}\underset{\text{(e)}}{<}
 \|\mi{reduced}^+((\upsilon_1^{\frac{1}{r}}\mult (a^*)^{q_a^*})\gle \varepsilon_2^{\frac{1}{r}})\|^{{\mc V}_{\alpha-1}}$;
$\|\upsilon_1\|^{{\mc V}_{\alpha-1}}\in (0,1]$,
$\|\upsilon_1^{\frac{1}{r}}\|^{{\mc V}_{\alpha-1}}=\left(\|\upsilon_1\|^{{\mc V}_{\alpha-1}}\right)^{\frac{1}{r}}\in (0,1]$,
$\|\varepsilon_2\|^{{\mc V}_{\alpha-1}}\in (0,1)$,
$\|\varepsilon_2^{\frac{1}{r}}\|^{{\mc V}_{\alpha-1}}=\left(\|\varepsilon_2\|^{{\mc V}_{\alpha-1}}\right)^{\frac{1}{r}}\in (0,1)$,
$\|\upsilon_1^{\frac{1}{r}}\mult (a^*)^{q_a^*}\|^{{\mc V}_{\alpha-1}}=\left(\|\upsilon_1\|^{{\mc V}_{\alpha-1}}\right)^{\frac{1}{r}}\fswedge {\mc V}_{\alpha-1}(a^*)^{q_a^*}\underset{\text{(\ref{eq7iiii})}}{<}
 \|\varepsilon_2^{\frac{1}{r}}\|^{{\mc V}_{\alpha-1}}=\left(\|\varepsilon_2\|^{{\mc V}_{\alpha-1}}\right)^{\frac{1}{r}}$,
${\mc V}_{\alpha-1}(a^*)^{q_a^*}<\frac{\left(\|\varepsilon_2\|^{{\mc V}_{\alpha-1}}\right)^{\frac{1}{r}}}
                                      {\left(\|\upsilon_1\|^{{\mc V}_{\alpha-1}}\right)^{\frac{1}{r}}}=\left(\frac{\|\varepsilon_2\|^{{\mc V}_{\alpha-1}}}
                                                                                                                  {\|\upsilon_1\|^{{\mc V}_{\alpha-1}}}\right)^{\frac{1}{r}}=
                                 {\mc V}_{\alpha-1}(a^*)^{v_a^*}$,
${\mc V}_{\alpha-1}(a^*)\in (0,1)$,
$v_a^*<q_a^*$, which is a contradiction with $q_a^*<v_a^*$.

Case 2.10.1.1.3:
$\diamond=\gle$.
Then $\varepsilon_1\diamond \varepsilon_2=\varepsilon_1\gle \varepsilon_2=(\upsilon_1\mult \delta(\alpha-1)^r)\gle \varepsilon_2\in \mi{clo}$,
$\mi{atoms}(\upsilon_1)\cup \mi{qatoms}(\upsilon_1), \mi{atoms}(\varepsilon_2)\cup \mi{qatoms}(\varepsilon_2)\subseteq \mi{dom}({\mc V}_{\alpha-1})$,
$\upsilon_1, \varepsilon_2\in \{\gu\}\cup \mi{GConj}_{{\mc A}^\gu}^{{\mc L}\cup \tilde{\mbb{W}}^*}$,
$\mi{atoms}(\upsilon_1)\cup \mi{tcons}(\upsilon_1)\cup \mi{qatoms}(\upsilon_1), \mi{atoms}(\varepsilon_2)\cup \mi{tcons}(\varepsilon_2)\cup \mi{qatoms}(\varepsilon_2)\subseteq 
 {\mc A}^\gu=\mi{atoms}(\mbb{S})\cup \{\gu\}\cup (\mi{tcons}(\mbb{S})\cap \overline{C}_{\mc L})\cup \mi{qatoms}(\mbb{S})$;
there exist $\{l_0,\dots,l_n\}\subseteq \mbb{S}$ being guarded with respect to $\mbb{S}$,
$\langle l_0\rangle,\dots,\langle l_n\rangle\in \langle \mbb{S}\rangle$, $r_0,\dots,r_n\in \mbb{Q}^+$ satisfying 
$(\upsilon_1\mult \delta(\alpha-1)^r)\gle \varepsilon_2=\mi{reduced}(\bigmult_{i=0}^n \langle l_i\rangle^{r_i})\in \mi{clo}$;
$\delta(\alpha-1)\in \mi{atoms}(\mbb{S})\cup \mi{qatoms}(\mbb{S})$,
$\mi{atoms}(\upsilon_1)\cup \mi{qatoms}(\upsilon_1)\cup \mi{atoms}(\delta(\alpha-1))\cup \mi{qatoms}(\delta(\alpha-1))\cup \mi{atoms}(\varepsilon_2)\cup \mi{qatoms}(\varepsilon_2)\subseteq 
 \mi{atoms}(\mi{reduced}(\bigmult_{i=0}^n \langle l_i\rangle^{r_i}))\cup \mi{qatoms}(\mi{reduced}(\bigmult_{i=0}^n \langle l_i\rangle^{r_i}))\underset{\text{(\ref{eq7g})}}{\subseteq}
 \mi{atoms}(\bigmult_{i=0}^n \langle l_i\rangle^{r_i})\cup \mi{qatoms}(\bigmult_{i=0}^n \langle l_i\rangle^{r_i})=
 \mi{atoms}(l_0,\dots,l_n)\cup \mi{qatoms}(l_0,\dots,l_n)$,
$\{\gz\gle a \,|\, a\in \mi{atoms}(\upsilon_1)\cup \mi{qatoms}(\upsilon_1)\cup \mi{atoms}(\delta(\alpha-1))\cup \mi{qatoms}(\delta(\alpha-1))\cup \mi{atoms}(\varepsilon_2)\cup \mi{qatoms}(\varepsilon_2)\}\subseteq 
 \{\gz\gle a \,|\, a\in \mi{atoms}(l_0,\dots,l_n)\cup \mi{qatoms}(l_0,\dots,l_n)\}\subseteq \mbb{S}$,
$\gz\gle \delta(\alpha-1)\in \mbb{S}$;
for all $c\in \mi{tcons}(\upsilon_1)\cup \mi{tcons}(\varepsilon_2)\subseteq \{\gu\}\cup (\mi{tcons}(\mbb{S})\cap \overline{C}_{\mc L})\subseteq \mi{dom}({\mc V}_{\alpha-1})$,
either $c=\gu$, ${\mc V}_{\alpha-1}(c)={\mc V}_{\alpha-1}(\gu)=1$,
or $c\in \mi{tcons}(\mbb{S})\cap \overline{C}_{\mc L}$, ${\mc V}_{\alpha-1}(c)=\underline{c}\in C_{\mc L}\subseteq (0,1)$;
${\mc V}_{\alpha-1}(c)\in (0,1]$;
for all $a\in \mi{atoms}(\upsilon_1)\cup \mi{qatoms}(\upsilon_1)\cup \mi{atoms}(\varepsilon_2)\cup \mi{qatoms}(\varepsilon_2)\subseteq \mi{dom}({\mc V}_{\alpha-1})$,
$\gz\gle a\in \mbb{S}$, 
$\gz\gle a\in \langle \mbb{S}\rangle$,
$\mi{dom}({\mc V}_{\alpha-1})=\mi{tcons}(\mbb{S})\cup \delta[\alpha-1]$,
$a\in \delta[\alpha-1]$;
by the induction hypothesis for $\alpha-1$, ${\mc V}_{\alpha-1}(a)\underset{\text{(g)}}{\in} (0,1]$;
$\|\upsilon_1\|^{{\mc V}_{\alpha-1}}, \|\varepsilon_2\|^{{\mc V}_{\alpha-1}}\in (0,1]$,
$((\upsilon_1\mult \delta(\alpha-1)^r)\gle \varepsilon_2)^{\frac{1}{r}}=(\upsilon_1^{\frac{1}{r}}\mult \delta(\alpha-1)^{\frac{r}{r}})\gle \varepsilon_2^{\frac{1}{r}}=
 (\upsilon_1^{\frac{1}{r}}\mult \delta(\alpha-1))\gle \varepsilon_2^{\frac{1}{r}}\underset{\text{(\ref{eq8d})}}{\in} \mi{clo}$.
We get three cases for $\|\upsilon_1\|^{{\mc V}_{\alpha-1}}$ and $\|\varepsilon_2\|^{{\mc V}_{\alpha-1}}$.

Case 2.10.1.1.3.1:
$\|\upsilon_1\|^{{\mc V}_{\alpha-1}}<\|\varepsilon_2\|^{{\mc V}_{\alpha-1}}$.
Then $\mi{atoms}(\varepsilon_1)\cup \mi{qatoms}(\varepsilon_1)\subseteq \mi{dom}({\mc V}_\alpha)$,
$\mi{atoms}(\upsilon_1)\cup \mi{qatoms}(\upsilon_1),\linebreak[4] \mi{atoms}(\varepsilon_2)\cup \mi{qatoms}(\varepsilon_2)\subseteq \mi{dom}({\mc V}_{\alpha-1})\subseteq \mi{dom}({\mc V}_\alpha)$,
\begin{alignat*}{1}
& \|\varepsilon_1\|^{{\mc V}_\alpha}=\|\upsilon_1\mult \delta(\alpha-1)^r\|^{{\mc V}_\alpha}=
  \|\upsilon_1\|^{{\mc V}_\alpha}\fswedge {\mc V}_\alpha(\delta(\alpha-1))^r\overset{\text{(b)}}{=\!\!=}
  \|\upsilon_1\|^{{\mc V}_{\alpha-1}}\fswedge {\mc V}_\alpha(\delta(\alpha-1))^r\leq \\
& \|\upsilon_1\|^{{\mc V}_{\alpha-1}}<\|\varepsilon_2\|^{{\mc V}_{\alpha-1}}\overset{\text{(b)}}{=\!\!=} \|\varepsilon_2\|^{{\mc V}_\alpha};
\end{alignat*}
(e) holds.

Case 2.10.1.1.3.2:
$\|\upsilon_1\|^{{\mc V}_{\alpha-1}}=\|\varepsilon_2\|^{{\mc V}_{\alpha-1}}\in (0,1]$.
Then $\mbb{E}_{\alpha-1}=\emptyset$;
by (\ref{eq8j}b), $0\leq \bigfvee \mbb{DE}_{\alpha-1}\leq \sigma_{\alpha-1}\leq \bigfwedge \mbb{UE}_{\alpha-1}\leq 1$;
by (\ref{eq8j}c), $0\leq \bigfvee \mbb{D}_{\alpha-1}\leq \sigma_{\alpha-1}\leq \bigfwedge \mbb{U}_{\alpha-1}\leq 1$;
\begin{alignat*}{1}
& 0\leq \mi{max}(\bigfvee \mbb{DE}_{\alpha-1},\bigfvee \mbb{D}_{\alpha-1})\leq \\
& \sigma_{\alpha-1}=\frac{\mi{max}(\bigfvee \mbb{DE}_{\alpha-1},\bigfvee \mbb{D}_{\alpha-1})+\mi{min}(\bigfwedge \mbb{UE}_{\alpha-1},\bigfwedge \mbb{U}_{\alpha-1})}{2}\leq \\
& \mi{min}(\bigfwedge \mbb{UE}_{\alpha-1},\bigfwedge \mbb{U}_{\alpha-1})\leq \bigfwedge \mbb{U}_{\alpha-1}\leq 1.                     
\end{alignat*}
We get two cases for $\mi{max}(\bigfvee \mbb{DE}_{\alpha-1},\bigfvee \mbb{D}_{\alpha-1})$, $\mi{min}(\bigfwedge \mbb{UE}_{\alpha-1},\bigfwedge \mbb{U}_{\alpha-1})$, and $\bigfwedge \mbb{U}_{\alpha-1}$.

Case 2.10.1.1.3.2.1:
$\mi{max}(\bigfvee \mbb{DE}_{\alpha-1},\bigfvee \mbb{D}_{\alpha-1})<\mi{min}(\bigfwedge \mbb{UE}_{\alpha-1},\bigfwedge \mbb{U}_{\alpha-1})$
or $\mi{min}(\bigfwedge \mbb{UE}_{\alpha-1},\bigfwedge \mbb{U}_{\alpha-1})<\bigfwedge \mbb{U}_{\alpha-1}$.
Then $\|\upsilon_1\|^{{\mc V}_{\alpha-1}}=\|\varepsilon_2\|^{{\mc V}_{\alpha-1}}\in (0,1]$,
$\mi{atoms}(\varepsilon_1)\cup \mi{qatoms}(\varepsilon_1)\subseteq \mi{dom}({\mc V}_\alpha)$,
$\mi{atoms}(\upsilon_1)\cup \mi{qatoms}(\upsilon_1), \mi{atoms}(\varepsilon_2)\cup \mi{qatoms}(\varepsilon_2)\subseteq \mi{dom}({\mc V}_{\alpha-1})\subseteq \mi{dom}({\mc V}_\alpha)$,
\begin{alignat*}{1}
& \mi{max}(\bigfvee \mbb{DE}_{\alpha-1},\bigfvee \mbb{D}_{\alpha-1})< \\
& {\mc V}_\alpha(\delta(\alpha-1))=\sigma_{\alpha-1}=\frac{\mi{max}(\bigfvee \mbb{DE}_{\alpha-1},\bigfvee \mbb{D}_{\alpha-1})+\mi{min}(\bigfwedge \mbb{UE}_{\alpha-1},\bigfwedge \mbb{U}_{\alpha-1})}{2}< \\
& \mi{min}(\bigfwedge \mbb{UE}_{\alpha-1},\bigfwedge \mbb{U}_{\alpha-1})\leq \bigfwedge \mbb{U}_{\alpha-1}\leq 1 \\[1mm]                     
& \text{or}\ \mi{max}(\bigfvee \mbb{DE}_{\alpha-1},\bigfvee \mbb{D}_{\alpha-1})\leq \\
& {\mc V}_\alpha(\delta(\alpha-1))=\sigma_{\alpha-1}=\frac{\mi{max}(\bigfvee \mbb{DE}_{\alpha-1},\bigfvee \mbb{D}_{\alpha-1})+\mi{min}(\bigfwedge \mbb{UE}_{\alpha-1},\bigfwedge \mbb{U}_{\alpha-1})}{2}\leq \\
& \mi{min}(\bigfwedge \mbb{UE}_{\alpha-1},\bigfwedge \mbb{U}_{\alpha-1})<\bigfwedge \mbb{U}_{\alpha-1}\leq 1; \\[1mm]
& {\mc V}_\alpha(\delta(\alpha-1))<1, \\[1mm]                     
& \|\varepsilon_1\|^{{\mc V}_\alpha}=\|\upsilon_1\mult \delta(\alpha-1)^r\|^{{\mc V}_\alpha}=
  \|\upsilon_1\|^{{\mc V}_\alpha}\fswedge {\mc V}_\alpha(\delta(\alpha-1))^r\overset{\text{(b)}}{=\!\!=}
  \|\upsilon_1\|^{{\mc V}_{\alpha-1}}\fswedge {\mc V}_\alpha(\delta(\alpha-1))^r< \\
& \|\upsilon_1\|^{{\mc V}_{\alpha-1}}=\|\varepsilon_2\|^{{\mc V}_{\alpha-1}}\overset{\text{(b)}}{=\!\!=} \|\varepsilon_2\|^{{\mc V}_\alpha};
\end{alignat*}
(e) holds.

Case 2.10.1.1.3.2.2:
$\mi{max}(\bigfvee \mbb{DE}_{\alpha-1},\bigfvee \mbb{D}_{\alpha-1})=\mi{min}(\bigfwedge \mbb{UE}_{\alpha-1},\bigfwedge \mbb{U}_{\alpha-1})=\bigfwedge \mbb{U}_{\alpha-1}$.
We get two cases for $\bigfwedge \mbb{U}_{\alpha-1}$.

Case 2.10.1.1.3.2.2.1:
There exists $\delta(\alpha-1)^{r^*}\gle \varepsilon^*\in \mi{clo}$,
$r^*\in \mbb{Q}^+$, $\varepsilon^*\in \{\gu\}\cup \mi{GConj}_{\mc A}^{{\mc L}\cup \tilde{\mbb{W}}^*}$,
$\mi{atoms}(\varepsilon^*)\cup \mi{qatoms}(\varepsilon^*)\subseteq \mi{dom}({\mc V}_{\alpha-1})$, such that
$\mi{max}(\bigfvee \mbb{DE}_{\alpha-1},\bigfvee \mbb{D}_{\alpha-1})=\bigfwedge \mbb{U}_{\alpha-1}=\left(\|\varepsilon^*\|^{{\mc V}_{\alpha-1}}\right)^{\frac{1}{r^*}}\in \mbb{U}_{\alpha-1}\underset{\text{(\ref{eq8jj}a)}}{\subseteq} (0,1]$.
We have that ${\mc ICC}(\alpha)$ holds.
Then $\mbb{E}_{\alpha-1}=\emptyset$;
for $\varepsilon_1=\gu$, $r=r^*$, $\varepsilon_2=\varepsilon^*$,
there does not exist $(\varepsilon_1\mult \delta(\alpha-1)^r)\gle \varepsilon_2=(\gu\mult \delta(\alpha-1)^{r^*})\gle \varepsilon^*=\delta(\alpha-1)^{r^*}\gle \varepsilon^*\in \mi{clo}$, 
$\varepsilon_2=\varepsilon^*\in \{\gu\}\cup \mi{GConj}_{\mc A}^{{\mc L}\cup \tilde{\mbb{W}}^*}$, 
$\mi{atoms}(\varepsilon_2)\cup \mi{qatoms}(\varepsilon_2)=\mi{atoms}(\varepsilon^*)\cup \mi{qatoms}(\varepsilon^*)\subseteq \mi{dom}({\mc V}_{\alpha-1})$, 
$0<\|\varepsilon_2\|^{{\mc V}_{\alpha-1}}=\|\varepsilon^*\|^{{\mc V}_{\alpha-1}}\leq \|\varepsilon_1\|^{{\mc V}_{\alpha-1}}={\mc V}_{\alpha-1}(\gu)=1$,
$r=r^*\in \mbb{Q}^+$, satisfying
$\mi{max}(\bigfvee \mbb{DE}_{\alpha-1},\bigfvee \mbb{D}_{\alpha-1})=\bigfwedge \mbb{U}_{\alpha-1}=\left(\frac{\|\varepsilon_2\|^{{\mc V}_{\alpha-1}}}
                                                                                                             {\|\varepsilon_1\|^{{\mc V}_{\alpha-1}}}\right)^{\frac{1}{r}}=
                                                                                                  \left(\frac{\|\varepsilon^*\|^{{\mc V}_{\alpha-1}}}
                                                                                                             {1}\right)^{\frac{1}{r^*}}=
                                                                                                  \left(\|\varepsilon^*\|^{{\mc V}_{\alpha-1}}\right)^{\frac{1}{r^*}}$;
$\|\varepsilon^*\|^{{\mc V}_{\alpha-1}}=\left(\|\varepsilon^*\|^{{\mc V}_{\alpha-1}}\right)^{\frac{r^*}{r^*}}\in (0,1]$, which is a contradiction.

Case 2.10.1.1.3.2.2.2:
There does not exist $\delta(\alpha-1)^{r^*}\gle \varepsilon^*\in \mi{clo}$,
$r^*\in \mbb{Q}^+$, $\varepsilon^*\in \{\gu\}\cup \mi{GConj}_{\mc A}^{{\mc L}\cup \tilde{\mbb{W}}^*}$,
$\mi{atoms}(\varepsilon^*)\cup \mi{qatoms}(\varepsilon^*)\subseteq \mi{dom}({\mc V}_{\alpha-1})$, such that
$\bigfwedge \mbb{U}_{\alpha-1}=\left(\|\varepsilon^*\|^{{\mc V}_{\alpha-1}}\right)^{\frac{1}{r^*}}\in \mbb{U}_{\alpha-1}$.
Then $\delta(\alpha-1)\in \mi{atoms}(\mbb{S})\cup \mi{qatoms}(\mbb{S})$,
$\delta(\alpha-1)\in \mi{GConj}_{{\mc A}^\gu}^{{\mc L}\cup \tilde{\mbb{W}}^*}$,
$(\mi{atoms}(\delta(\alpha-1))\cup \mi{tcons}(\delta(\alpha-1))\cup \mi{qatoms}(\delta(\alpha-1)))\cap (\mi{atoms}(\gu)\cup \mi{tcons}(\gu)\cup \mi{qatoms}(\gu))=
 \{\delta(\alpha-1)\}\cap \{\gu\}=\emptyset$,
$\gu\not\in \mi{GConj}_{\mi{tcons}(S)\cap \overline{C}_{\mc L}}^{\mc L}$;
by (\ref{eq8l}b) for $\gu$ and $\delta(\alpha-1)$, either $\gu\gleq \delta(\alpha-1)\in \mbb{S}$ or $\delta(\alpha-1)\gle \gu\in \mbb{S}$;
${\mc A}^\gu=\mi{atoms}(\mbb{S})\cup \{\gu\}\cup (\mi{tcons}(\mbb{S})\cap \overline{C}_{\mc L})\cup \mi{qatoms}(\mbb{S})\subseteq
             \mi{GAtom}_{{\mc L}\cup \tilde{\mbb{W}}^*}\cup \{\gu\}\cup \overline{C}_{\mc L}\cup \mi{GQAtom}_{{\mc L}\cup \tilde{\mbb{W}}^*}$,
$\gu\gleq \delta(\alpha-1), \delta(\alpha-1)\gle \gu\in \mi{GOrdLit}_{{\mc A}^\gu}^{{\mc L}\cup \tilde{\mbb{W}}^*}\subseteq
                                                        \mi{GOrdLit}_{\mi{GAtom}_{{\mc L}\cup \tilde{\mbb{W}}^*}\cup \{\gu\}\cup \overline{C}_{\mc L}\cup \mi{GQAtom}_{{\mc L}\cup \tilde{\mbb{W}}^*}}^{{\mc L}\cup \tilde{\mbb{W}}^*}$,
$\delta(\alpha-1)\not\in \{\gz,\gu\}$,
$\delta(\alpha-1)\not\sqsubseteq \gu$;
$\gu\gleq \delta(\alpha-1)$ and $\delta(\alpha-1)\gle \gu$ are not contradictions and tautologies;
$\gz\gle \delta(\alpha-1)\in \mbb{S}$;
either $\{\gu\gleq \delta(\alpha-1)\}\subseteq \mbb{S}$ is guarded with respect to $\mbb{S}$,
or $\{\delta(\alpha-1)\gle \gu\}\subseteq \mbb{S}$ is guarded with respect to $\mbb{S}$;
either $\gu\gleq \delta(\alpha-1)\in \langle \mbb{S}\rangle$ or $\delta(\alpha-1)\gle \gu\in \langle \mbb{S}\rangle$,
either $\gu\gleq \delta(\alpha-1)=\mi{reduced}(\gu\gleq \delta(\alpha-1))\in \mi{clo}$
or $\delta(\alpha-1)\gle \gu=\mi{reduced}(\delta(\alpha-1)\gle \gu)\in \mi{clo}$;
either $\gu\gleq \delta(\alpha-1)\in \mi{clo}$,
$(\upsilon_1^{\frac{1}{r}}\mult \delta(\alpha-1))\gle \varepsilon_2^{\frac{1}{r}}\in \mi{clo}$,
$(\mi{atoms}(\upsilon_1^{\frac{1}{r}})\cup (\mi{tcons}(\upsilon_1^{\frac{1}{r}})\cap \overline{C}_{\mc L})\cup \mi{qatoms}(\upsilon_1^{\frac{1}{r}}))\cap 
 (\mi{atoms}(\varepsilon_2^{\frac{1}{r}})\cup (\mi{tcons}(\varepsilon_2^{\frac{1}{r}})\cap \overline{C}_{\mc L})\cup \mi{qatoms}(\varepsilon_2^{\frac{1}{r}}))=
 (\mi{atoms}(\upsilon_1^{\frac{1}{r}}\mult \delta(\alpha-1))\cup (\mi{tcons}(\upsilon_1^{\frac{1}{r}}\mult \delta(\alpha-1))\cap \overline{C}_{\mc L})\cup \mi{qatoms}(\upsilon_1^{\frac{1}{r}}\mult \delta(\alpha-1)))\cap
 (\mi{atoms}(\varepsilon_2^{\frac{1}{r}})\cup (\mi{tcons}(\varepsilon_2^{\frac{1}{r}})\cap \overline{C}_{\mc L})\cup \mi{qatoms}(\varepsilon_2^{\frac{1}{r}}))=
 (\mi{atoms}(\upsilon_1^{\frac{1}{r}})\cup \mi{atoms}(\delta(\alpha-1))\cup ((\mi{tcons}(\upsilon_1^{\frac{1}{r}})\cup \mi{tcons}(\delta(\alpha-1)))\cap \overline{C}_{\mc L})\cup \mi{qatoms}(\upsilon_1^{\frac{1}{r}})\cup \mi{qatoms}(\delta(\alpha-1)))\cap
 (\mi{atoms}(\varepsilon_2^{\frac{1}{r}})\cup (\mi{tcons}(\varepsilon_2^{\frac{1}{r}})\cap \overline{C}_{\mc L})\cup \mi{qatoms}(\varepsilon_2^{\frac{1}{r}}))\overset{\text{(\ref{eq8aaa})}}{=\!\!=} \emptyset$,
\begin{alignat*}{1}
& \mi{reduced}(((\upsilon_1^{\frac{1}{r}}\mult \delta(\alpha-1))\gle \varepsilon_2^{\frac{1}{r}})\mult (\gu\gleq \delta(\alpha-1)))= \\
& \mi{reduced}((\upsilon_1^{\frac{1}{r}}\mult \delta(\alpha-1))\gle (\varepsilon_2^{\frac{1}{r}}\mult \delta(\alpha-1)))\overset{\text{(\ref{eq7h})}}{=\!\!=} \\
& \mi{reduced}(\upsilon_1^{\frac{1}{r}}\gle \varepsilon_2^{\frac{1}{r}})=\upsilon_1^{\frac{1}{r}}\gle \varepsilon_2^{\frac{1}{r}}\underset{\text{(\ref{eq8c})}}{\in} \mi{clo},
\end{alignat*}
$\mi{atoms}(\upsilon_1^{\frac{1}{r}})\cup \mi{qatoms}(\upsilon_1^{\frac{1}{r}})=\mi{atoms}(\upsilon_1)\cup \mi{qatoms}(\upsilon_1)\subseteq \mi{dom}({\mc V}_{\alpha-1})\subseteq \mi{dom}({\mc V}_\alpha)$,
$\mi{atoms}(\varepsilon_2^{\frac{1}{r}})\cup \mi{qatoms}(\varepsilon_2^{\frac{1}{r}})=\mi{atoms}(\varepsilon_2)\cup \mi{qatoms}(\varepsilon_2)\subseteq \mi{dom}({\mc V}_{\alpha-1})\subseteq \mi{dom}({\mc V}_\alpha)$;
by the induction hypothesis for $\alpha-1$, 
$\|\upsilon_1^{\frac{1}{r}}\|^{{\mc V}_{\alpha-1}}=\left(\|\upsilon_1\|^{{\mc V}_{\alpha-1}}\right)^{\frac{1}{r}}\underset{\text{(e)}}{<} 
 \|\varepsilon_2^{\frac{1}{r}}\|^{{\mc V}_{\alpha-1}}=\left(\|\varepsilon_2\|^{{\mc V}_{\alpha-1}}\right)^{\frac{1}{r}}$;
$\|\upsilon_1\|^{{\mc V}_{\alpha-1}}=\left(\|\upsilon_1\|^{{\mc V}_{\alpha-1}}\right)^{\frac{r}{r}}<\|\varepsilon_2\|^{{\mc V}_{\alpha-1}}=\left(\|\varepsilon_2\|^{{\mc V}_{\alpha-1}}\right)^{\frac{r}{r}}$,
which is a contradiction with $\|\upsilon_1\|^{{\mc V}_{\alpha-1}}=\|\varepsilon_2\|^{{\mc V}_{\alpha-1}}\in (0,1]$;
or $\delta(\alpha-1)\gle \gu\in \mi{clo}$;
$\delta(\alpha-1)\gle \gu\in \mi{clo}$,
${\mc V}_{\alpha-1}(\gu)\in \mbb{U}_{\alpha-1}$,
$\bigfwedge \mbb{U}_{\alpha-1}\leq 1$,
$\bigfwedge \mbb{U}_{\alpha-1}\neq {\mc V}_{\alpha-1}(\gu)=1$,
$\bigfwedge \mbb{U}_{\alpha-1}<1$,
$\mi{atoms}(\varepsilon_1)\cup \mi{qatoms}(\varepsilon_1)\subseteq \mi{dom}({\mc V}_\alpha)$,
\begin{alignat*}{1}
& {\mc V}_\alpha(\delta(\alpha-1))=\sigma_{\alpha-1}\leq \bigfwedge \mbb{U}_{\alpha-1}<1, \\[1mm]
& \|\varepsilon_1\|^{{\mc V}_\alpha}=\|\upsilon_1\mult \delta(\alpha-1)^r\|^{{\mc V}_\alpha}=
  \|\upsilon_1\|^{{\mc V}_\alpha}\fswedge {\mc V}_\alpha(\delta(\alpha-1))^r\overset{\text{(b)}}{=\!\!=}
  \|\upsilon_1\|^{{\mc V}_{\alpha-1}}\fswedge {\mc V}_\alpha(\delta(\alpha-1))^r< \\
& \|\upsilon_1\|^{{\mc V}_{\alpha-1}}=\|\varepsilon_2\|^{{\mc V}_{\alpha-1}}\overset{\text{(b)}}{=\!\!=} \|\varepsilon_2\|^{{\mc V}_\alpha};
\end{alignat*}
(e) holds.

Case 2.10.1.1.3.3:
$\|\varepsilon_2\|^{{\mc V}_{\alpha-1}}<\|\upsilon_1\|^{{\mc V}_{\alpha-1}}\leq {\mc V}_{\alpha-1}(\gu)=1$.
Then $\mi{atoms}(\upsilon_1)\cup \mi{qatoms}(\upsilon_1), \mi{atoms}(\varepsilon_2)\cup \mi{qatoms}(\varepsilon_2)\subseteq \mi{dom}({\mc V}_{\alpha-1})$,
$\varepsilon_2\neq \gu$,
$\varepsilon_2\in \mi{GConj}_{{\mc A}^\gu}^{{\mc L}\cup \tilde{\mbb{W}}^*}$,
$\mi{atoms}(\varepsilon_2)\cup \mi{tcons}(\varepsilon_2)\cup \mi{qatoms}(\varepsilon_2)\subseteq {\mc A}^\gu=\mi{atoms}(\mbb{S})\cup \{\gu\}\cup (\mi{tcons}(\mbb{S})\cap \overline{C}_{\mc L})\cup \mi{qatoms}(\mbb{S})$,
$\mi{tcons}(\varepsilon_2)\subseteq \mi{tcons}(\mbb{S})\cap \overline{C}_{\mc L}\subseteq \mi{dom}({\mc V}_{\alpha-1})$, 
$\mi{atoms}(\varepsilon_2)\cup \mi{tcons}(\varepsilon_2)\cup \mi{qatoms}(\varepsilon_2)\subseteq \mi{atoms}(\mbb{S})\cup (\mi{tcons}(\mbb{S})\cap \overline{C}_{\mc L})\cup \mi{qatoms}(\mbb{S})$,
$\|\upsilon_1\|^{{\mc V}_{\alpha-1}}, \|\varepsilon_2\|^{{\mc V}_{\alpha-1}}\in (0,1]$,
$\|\varepsilon_2\|^{{\mc V}_{\alpha-1}}, \left(\frac{\|\varepsilon_2\|^{{\mc V}_{\alpha-1}}}
                                                    {\|\upsilon_1\|^{{\mc V}_{\alpha-1}}}\right)^{\frac{1}{r}}\in (0,1)$;
there exists $a^*\in \mi{atoms}(\varepsilon_2)\cup \mi{tcons}(\varepsilon_2)\cup \mi{qatoms}(\varepsilon_2)\subseteq 
                     \mi{dom}({\mc V}_{\alpha-1})\cap (\mi{atoms}(\mbb{S})\cup (\mi{tcons}(\mbb{S})\cap \overline{C}_{\mc L})\cup \mi{qatoms}(\mbb{S}))$ satisfying ${\mc V}_{\alpha-1}(a^*)\in (0,1)$;
there exists $v_a^*\in \mbb{R}^+$ satisfying $\left(\frac{\|\varepsilon_2\|^{{\mc V}_{\alpha-1}}}
                                                         {\|\upsilon_1\|^{{\mc V}_{\alpha-1}}}\right)^{\frac{1}{r}}={\mc V}_{\alpha-1}(a^*)^{v_a^*}\in (0,1)$;
$\mbb{E}_{\alpha-1}=\emptyset$.
We get two cases for $\bigfwedge \mbb{U}_{\alpha-1}\underset{\text{(\ref{eq8j}c)}}{\in} [0,1]$ and $\left(\frac{\|\varepsilon_2\|^{{\mc V}_{\alpha-1}}}
                                                                                                               {\|\upsilon_1\|^{{\mc V}_{\alpha-1}}}\right)^{\frac{1}{r}}\in (0,1)$.

Case 2.10.1.1.3.3.1:
$\bigfwedge \mbb{U}_{\alpha-1}\leq \left(\frac{\|\varepsilon_2\|^{{\mc V}_{\alpha-1}}}
                                              {\|\upsilon_1\|^{{\mc V}_{\alpha-1}}}\right)^{\frac{1}{r}}$.
Then $\mbb{E}_{\alpha-1}=\emptyset$;
by (\ref{eq8j}b), $0\leq \bigfvee \mbb{DE}_{\alpha-1}\leq \sigma_{\alpha-1}\leq \bigfwedge \mbb{UE}_{\alpha-1}\leq 1$;
by (\ref{eq8j}c), $0\leq \bigfvee \mbb{D}_{\alpha-1}\leq \sigma_{\alpha-1}\leq \bigfwedge \mbb{U}_{\alpha-1}\leq 1$;
\begin{alignat*}{1}
& 0\leq \mi{max}(\bigfvee \mbb{DE}_{\alpha-1},\bigfvee \mbb{D}_{\alpha-1})\leq \\
& \sigma_{\alpha-1}=\frac{\mi{max}(\bigfvee \mbb{DE}_{\alpha-1},\bigfvee \mbb{D}_{\alpha-1})+\mi{min}(\bigfwedge \mbb{UE}_{\alpha-1},\bigfwedge \mbb{U}_{\alpha-1})}{2}\leq \\
& \mi{min}(\bigfwedge \mbb{UE}_{\alpha-1},\bigfwedge \mbb{U}_{\alpha-1})\leq \bigfwedge \mbb{U}_{\alpha-1}\leq 1.                     
\end{alignat*}
We get two cases for $\mi{max}(\bigfvee \mbb{DE}_{\alpha-1},\bigfvee \mbb{D}_{\alpha-1})$, $\mi{min}(\bigfwedge \mbb{UE}_{\alpha-1},\bigfwedge \mbb{U}_{\alpha-1})$, 
                     $\bigfwedge \mbb{U}_{\alpha-1}$, and $\left(\frac{\|\varepsilon_2\|^{{\mc V}_{\alpha-1}}}
                                                                      {\|\upsilon_1\|^{{\mc V}_{\alpha-1}}}\right)^{\frac{1}{r}}$.

Case 2.10.1.1.3.3.1.1:
$\mi{max}(\bigfvee \mbb{DE}_{\alpha-1},\bigfvee \mbb{D}_{\alpha-1})<\mi{min}(\bigfwedge \mbb{UE}_{\alpha-1},\bigfwedge \mbb{U}_{\alpha-1})$
or $\mi{min}(\bigfwedge \mbb{UE}_{\alpha-1},\bigfwedge \mbb{U}_{\alpha-1})<\bigfwedge \mbb{U}_{\alpha-1}$
or $\bigfwedge \mbb{U}_{\alpha-1}<\left(\frac{\|\varepsilon_2\|^{{\mc V}_{\alpha-1}}}
                                             {\|\upsilon_1\|^{{\mc V}_{\alpha-1}}}\right)^{\frac{1}{r}}$.
Then $\mi{atoms}(\varepsilon_1)\cup \mi{qatoms}(\varepsilon_1)\subseteq \mi{dom}({\mc V}_\alpha)$,
$\mi{atoms}(\upsilon_1)\cup \mi{qatoms}(\upsilon_1), \mi{atoms}(\varepsilon_2)\cup \mi{qatoms}(\varepsilon_2)\subseteq \mi{dom}({\mc V}_{\alpha-1})\subseteq \mi{dom}({\mc V}_\alpha)$,
$\|\upsilon_1\|^{{\mc V}_{\alpha-1}}\in (0,1]$,
\begin{alignat*}{1}
& \mi{max}(\bigfvee \mbb{DE}_{\alpha-1},\bigfvee \mbb{D}_{\alpha-1})< \\
& {\mc V}_\alpha(\delta(\alpha-1))=\sigma_{\alpha-1}=\frac{\mi{max}(\bigfvee \mbb{DE}_{\alpha-1},\bigfvee \mbb{D}_{\alpha-1})+\mi{min}(\bigfwedge \mbb{UE}_{\alpha-1},\bigfwedge \mbb{U}_{\alpha-1})}{2}< \\
& \mi{min}(\bigfwedge \mbb{UE}_{\alpha-1},\bigfwedge \mbb{U}_{\alpha-1})\leq \bigfwedge \mbb{U}_{\alpha-1}\leq \left(\frac{\|\varepsilon_2\|^{{\mc V}_{\alpha-1}}}
                                                                                                                          {\|\upsilon_1\|^{{\mc V}_{\alpha-1}}}\right)^{\frac{1}{r}} \\[1mm]                     
& \text{or}\ \mi{max}(\bigfvee \mbb{DE}_{\alpha-1},\bigfvee \mbb{D}_{\alpha-1})\leq \\
& {\mc V}_\alpha(\delta(\alpha-1))=\sigma_{\alpha-1}=\frac{\mi{max}(\bigfvee \mbb{DE}_{\alpha-1},\bigfvee \mbb{D}_{\alpha-1})+\mi{min}(\bigfwedge \mbb{UE}_{\alpha-1},\bigfwedge \mbb{U}_{\alpha-1})}{2}\leq \\
& \mi{min}(\bigfwedge \mbb{UE}_{\alpha-1},\bigfwedge \mbb{U}_{\alpha-1})<\bigfwedge \mbb{U}_{\alpha-1}\leq \left(\frac{\|\varepsilon_2\|^{{\mc V}_{\alpha-1}}}
                                                                                                                      {\|\upsilon_1\|^{{\mc V}_{\alpha-1}}}\right)^{\frac{1}{r}} \\[1mm]
& \text{or}\ \mi{max}(\bigfvee \mbb{DE}_{\alpha-1},\bigfvee \mbb{D}_{\alpha-1})\leq \\
& {\mc V}_\alpha(\delta(\alpha-1))=\sigma_{\alpha-1}=\frac{\mi{max}(\bigfvee \mbb{DE}_{\alpha-1},\bigfvee \mbb{D}_{\alpha-1})+\mi{min}(\bigfwedge \mbb{UE}_{\alpha-1},\bigfwedge \mbb{U}_{\alpha-1})}{2}\leq \\
& \mi{min}(\bigfwedge \mbb{UE}_{\alpha-1},\bigfwedge \mbb{U}_{\alpha-1})\leq \bigfwedge \mbb{U}_{\alpha-1}<\left(\frac{\|\varepsilon_2\|^{{\mc V}_{\alpha-1}}}
                                                                                                                      {\|\upsilon_1\|^{{\mc V}_{\alpha-1}}}\right)^{\frac{1}{r}}; \\[1mm]
& {\mc V}_\alpha(\delta(\alpha-1))<\left(\frac{\|\varepsilon_2\|^{{\mc V}_{\alpha-1}}}
                                              {\|\upsilon_1\|^{{\mc V}_{\alpha-1}}}\right)^{\frac{1}{r}}, \\[1mm]                     
& \|\varepsilon_1\|^{{\mc V}_\alpha}=\|\upsilon_1\mult \delta(\alpha-1)^r\|^{{\mc V}_\alpha}=
  \|\upsilon_1\|^{{\mc V}_\alpha}\fswedge {\mc V}_\alpha(\delta(\alpha-1))^r\overset{\text{(b)}}{=\!\!=}
  \|\upsilon_1\|^{{\mc V}_{\alpha-1}}\fswedge {\mc V}_\alpha(\delta(\alpha-1))^r< \\
& \|\upsilon_1\|^{{\mc V}_{\alpha-1}}\fswedge \left(\frac{\|\varepsilon_2\|^{{\mc V}_{\alpha-1}}}
                                                         {\|\upsilon_1\|^{{\mc V}_{\alpha-1}}}\right)^{\frac{r}{r}}=
  \|\upsilon_1\|^{{\mc V}_{\alpha-1}}\fswedge \frac{\|\varepsilon_2\|^{{\mc V}_{\alpha-1}}}
                                                   {\|\upsilon_1\|^{{\mc V}_{\alpha-1}}}=
  \|\varepsilon_2\|^{{\mc V}_{\alpha-1}}\overset{\text{(b)}}{=\!\!=} \|\varepsilon_2\|^{{\mc V}_\alpha};
\end{alignat*}
(e) holds.

Case 2.10.1.1.3.3.1.2:
$\mi{max}(\bigfvee \mbb{DE}_{\alpha-1},\bigfvee \mbb{D}_{\alpha-1})=\mi{min}(\bigfwedge \mbb{UE}_{\alpha-1},\bigfwedge \mbb{U}_{\alpha-1})=
 \bigfwedge \mbb{U}_{\alpha-1}=\left(\frac{\|\varepsilon_2\|^{{\mc V}_{\alpha-1}}}
                                          {\|\upsilon_1\|^{{\mc V}_{\alpha-1}}}\right)^{\frac{1}{r}}$.
We have that ${\mc ICC}(\alpha)$ holds.
Then $\mbb{E}_{\alpha-1}=\emptyset$;
for $\varepsilon_1=\upsilon_1$, 
there does not exist $(\varepsilon_1\mult \delta(\alpha-1)^r)\gle \varepsilon_2=(\upsilon_1\mult \delta(\alpha-1)^r)\gle \varepsilon_2\in \mi{clo}$, 
$\varepsilon_1=\upsilon_1\in \{\gu\}\cup \mi{GConj}_{{\mc A}^\gu}^{{\mc L}\cup \tilde{\mbb{W}}^*}=\{\gu\}\cup \mi{GConj}_{\mc A}^{{\mc L}\cup \tilde{\mbb{W}}^*}$,
$\varepsilon_2\in \mi{GConj}_{{\mc A}^\gu}^{{\mc L}\cup \tilde{\mbb{W}}^*}=\mi{GConj}_{\mc A}^{{\mc L}\cup \tilde{\mbb{W}}^*}\subset \{\gu\}\cup \mi{GConj}_{\mc A}^{{\mc L}\cup \tilde{\mbb{W}}^*}$, 
$\mi{atoms}(\varepsilon_1)\cup \mi{qatoms}(\varepsilon_1)=\mi{atoms}(\upsilon_1)\cup \mi{qatoms}(\upsilon_1)\subseteq \mi{dom}({\mc V}_{\alpha-1})$,
$\mi{atoms}(\varepsilon_2)\cup \mi{qatoms}(\varepsilon_2)\subseteq \mi{dom}({\mc V}_{\alpha-1})$, 
$0<\|\varepsilon_2\|^{{\mc V}_{\alpha-1}}\leq \|\varepsilon_1\|^{{\mc V}_{\alpha-1}}=\|\upsilon_1\|^{{\mc V}_{\alpha-1}}$, 
$r\in \mbb{Q}^+$, satisfying
$\mi{max}(\bigfvee \mbb{DE}_{\alpha-1},\bigfvee \mbb{D}_{\alpha-1})=\bigfwedge \mbb{U}_{\alpha-1}=\left(\frac{\|\varepsilon_2\|^{{\mc V}_{\alpha-1}}}
                                                                                                             {\|\varepsilon_1\|^{{\mc V}_{\alpha-1}}}\right)^{\frac{1}{r}}=
                                                                                                  \left(\frac{\|\varepsilon_2\|^{{\mc V}_{\alpha-1}}}
                                                                                                             {\|\upsilon_1\|^{{\mc V}_{\alpha-1}}}\right)^{\frac{1}{r}}$;
$(\upsilon_1\mult \delta(\alpha-1)^r)\gle \varepsilon_2\in \mi{clo}$,
$\mi{atoms}(\upsilon_1)\cup \mi{qatoms}(\upsilon_1), \mi{atoms}(\varepsilon_2)\cup \mi{qatoms}(\varepsilon_2)\subseteq \mi{dom}({\mc V}_{\alpha-1})$,
$\|\upsilon_1\|^{{\mc V}_{\alpha-1}}\in (0,1]$,
$\|\varepsilon_2\|^{{\mc V}_{\alpha-1}}\in (0,1)$, 
$0<\|\varepsilon_2\|^{{\mc V}_{\alpha-1}}<\|\upsilon_1\|^{{\mc V}_{\alpha-1}}$, which is a contradiction.

Case 2.10.1.1.3.3.2:
$\left(\frac{\|\varepsilon_2\|^{{\mc V}_{\alpha-1}}}
            {\|\upsilon_1\|^{{\mc V}_{\alpha-1}}}\right)^{\frac{1}{r}}<\bigfwedge \mbb{U}_{\alpha-1}$.
Then $\bigfwedge \mbb{U}_{\alpha-1}\in [0,1]$,
$\left(\frac{\|\varepsilon_2\|^{{\mc V}_{\alpha-1}}}
            {\|\upsilon_1\|^{{\mc V}_{\alpha-1}}}\right)^{\frac{1}{r}}\in (0,1)$,
$\bigfwedge \mbb{U}_{\alpha-1}\in (0,1]$,
$a^*\in \mi{atoms}(\varepsilon_2)\cup \mi{tcons}(\varepsilon_2)\cup \mi{qatoms}(\varepsilon_2)\subseteq 
        \mi{dom}({\mc V}_{\alpha-1})\cap (\mi{atoms}(\mbb{S})\cup (\mi{tcons}(\mbb{S})\cap \overline{C}_{\mc L})\cup \mi{qatoms}(\mbb{S}))$,
${\mc V}_{\alpha-1}(a^*)\in (0,1)$;
there exists $w_a^*\in \mbb{R}_0^+$ satisfying $\bigfwedge \mbb{U}_{\alpha-1}={\mc V}_{\alpha-1}(a^*)^{w_a^*}\in (0,1]$;
$\mi{atoms}(\upsilon_1)\cup \mi{qatoms}(\upsilon_1)\subseteq \mi{dom}({\mc V}_{\alpha-1})$,
$\|\upsilon_1\|^{{\mc V}_{\alpha-1}}\in (0,1]$,
\begin{equation*}
\left(\frac{\|\varepsilon_2\|^{{\mc V}_{\alpha-1}}}
           {\|\upsilon_1\|^{{\mc V}_{\alpha-1}}}\right)^{\frac{1}{r}}={\mc V}_{\alpha-1}(a^*)^{v_a^*}<\bigfwedge \mbb{U}_{\alpha-1}={\mc V}_{\alpha-1}(a^*)^{w_a^*},
\end{equation*}
$v_a^*\in \mbb{R}^+$,
$w_a^*<v_a^*$;
there exists $q_a^*\in \mbb{Q}^+$ satisfying $w_a^*<q_a^*<v_a^*$;
$(a^*)^{q_a^*}\in \mi{GConj}_{{\mc A}^\gu}^{{\mc L}\cup \tilde{\mbb{W}}^*}$,
$\mi{atoms}((a^*)^{q_a^*})\cup \mi{qatoms}((a^*)^{q_a^*})=\mi{atoms}(a^*)\cup \mi{qatoms}(a^*)\subseteq \{a^*\}\subseteq \mi{dom}({\mc V}_{\alpha-1})$,
$\delta(\alpha-1)\in \mi{atoms}(\mbb{S})\cup \mi{qatoms}(\mbb{S})$,
$\delta(\alpha-1)\in \mi{GConj}_{{\mc A}^\gu}^{{\mc L}\cup \tilde{\mbb{W}}^*}$,
$\delta(\alpha-1)\not\in \mi{dom}({\mc V}_{\alpha-1})\supseteq \mi{atoms}(a^*)\cup \mi{qatoms}(a^*)$,
$\delta(\alpha-1)\neq a^*$,
$(\mi{atoms}(\delta(\alpha-1))\cup \mi{tcons}(\delta(\alpha-1))\cup \mi{qatoms}(\delta(\alpha-1)))\cap (\mi{atoms}((a^*)^{q_a^*})\cup \mi{tcons}((a^*)^{q_a^*})\cup \mi{qatoms}((a^*)^{q_a^*}))=
 \{\delta(\alpha-1)\}\cap \{a^*\}=\emptyset$,
$\delta(\alpha-1)\not\in \mi{tcons}(S)\cap \overline{C}_{\mc L}$,
$\delta(\alpha-1)\not\in \mi{GConj}_{\mi{tcons}(S)\cap \overline{C}_{\mc L}}^{\mc L}$;
by (\ref{eq8l}b) for $(a^*)^{q_a^*}$ and $\delta(\alpha-1)$, either $(a^*)^{q_a^*}\gleq \delta(\alpha-1)\in \mbb{S}$ or $\delta(\alpha-1)\gle (a^*)^{q_a^*}\in \mbb{S}$;
${\mc A}^\gu=\mi{atoms}(\mbb{S})\cup \{\gu\}\cup (\mi{tcons}(\mbb{S})\cap \overline{C}_{\mc L})\cup \mi{qatoms}(\mbb{S})\subseteq
             \mi{GAtom}_{{\mc L}\cup \tilde{\mbb{W}}^*}\cup \{\gu\}\cup \overline{C}_{\mc L}\cup \mi{GQAtom}_{{\mc L}\cup \tilde{\mbb{W}}^*}$,
$(a^*)^{q_a^*}\gleq \delta(\alpha-1), \delta(\alpha-1)\gle (a^*)^{q_a^*}\in \mi{GOrdLit}_{{\mc A}^\gu}^{{\mc L}\cup \tilde{\mbb{W}}^*}\subseteq
                                                                            \mi{GOrdLit}_{\mi{GAtom}_{{\mc L}\cup \tilde{\mbb{W}}^*}\cup \{\gu\}\cup \overline{C}_{\mc L}\cup \mi{GQAtom}_{{\mc L}\cup \tilde{\mbb{W}}^*}}^{{\mc L}\cup \tilde{\mbb{W}}^*}$,
$\delta(\alpha-1), (a^*)^{q_a^*}\not\in \{\gz,\gu\}$,
$\delta(\alpha-1)\not\sqsubseteq (a^*)^{q_a^*}$;
$(a^*)^{q_a^*}\gleq \delta(\alpha-1)$ and $\delta(\alpha-1)\gle (a^*)^{q_a^*}$ are not contradictions and tautologies;
$\gz\gle \delta(\alpha-1)\in \mbb{S}$,
$\{\gz\gle a \,|\, a\in \mi{atoms}(\varepsilon_2)\cup \mi{qatoms}(\varepsilon_2)\}\subseteq \mbb{S}$;
if $a^*\in \mi{atoms}(\varepsilon_2)\cup \mi{qatoms}(\varepsilon_2)$, $\gz\gle a^*\in \mbb{S}$;
either $\{(a^*)^{q_a^*}\gleq \delta(\alpha-1)\}\subseteq \mbb{S}$ is guarded with respect to $\mbb{S}$,
or $\{\delta(\alpha-1)\gle (a^*)^{q_a^*}\}\subseteq \mbb{S}$ is guarded with respect to $\mbb{S}$;
either $(a^*)^{q_a^*}\gleq \delta(\alpha-1)\in \langle \mbb{S}\rangle$ or $\delta(\alpha-1)\gle (a^*)^{q_a^*}\in \langle \mbb{S}\rangle$,
either $(a^*)^{q_a^*}\gleq \delta(\alpha-1)=\mi{reduced}((a^*)^{q_a^*}\gleq \delta(\alpha-1))\in \mi{clo}$
or $\delta(\alpha-1)\gle (a^*)^{q_a^*}=\mi{reduced}(\delta(\alpha-1)\gle (a^*)^{q_a^*})\in \mi{clo}$.
We get two cases for $(a^*)^{q_a^*}\gleq \delta(\alpha-1)$ and $\delta(\alpha-1)\gle (a^*)^{q_a^*}$.

Case 2.10.1.1.3.3.2.1:
$(a^*)^{q_a^*}\gleq \delta(\alpha-1)\in \mi{clo}$.
Then $(\upsilon_1^{\frac{1}{r}}\mult \delta(\alpha-1))\gle \varepsilon_2^{\frac{1}{r}}\in \mi{clo}$,
\begin{alignat*}{1}
& \mi{reduced}(((\upsilon_1^{\frac{1}{r}}\mult \delta(\alpha-1))\gle \varepsilon_2^{\frac{1}{r}})\mult ((a^*)^{q_a^*}\gleq \delta(\alpha-1)))= \\
& \mi{reduced}((\upsilon_1^{\frac{1}{r}}\mult (a^*)^{q_a^*}\mult \delta(\alpha-1))\gle (\varepsilon_2^{\frac{1}{r}}\mult \delta(\alpha-1)))\overset{\text{(\ref{eq7h})}}{=\!\!=} \\
& \mi{reduced}((\upsilon_1^{\frac{1}{r}}\mult (a^*)^{q_a^*})\gle \varepsilon_2^{\frac{1}{r}})= \\
& \mi{reduced}^-((\upsilon_1^{\frac{1}{r}}\mult (a^*)^{q_a^*})\gle \varepsilon_2^{\frac{1}{r}})\gle
  \mi{reduced}^+((\upsilon_1^{\frac{1}{r}}\mult (a^*)^{q_a^*})\gle \varepsilon_2^{\frac{1}{r}})\underset{\text{(\ref{eq8c})}}{\in} \mi{clo},
\end{alignat*}
$\mi{atoms}(\upsilon_1)\cup \mi{qatoms}(\upsilon_1), \mi{atoms}(a^*)\cup \mi{qatoms}(a^*)\subseteq \mi{dom}({\mc V}_{\alpha-1})$,
$\mi{atoms}(\mi{reduced}^-((\upsilon_1^{\frac{1}{r}}\mult (a^*)^{q_a^*})\gle \varepsilon_2^{\frac{1}{r}}))\cup\linebreak[4] 
 \mi{qatoms}(\mi{reduced}^-((\upsilon_1^{\frac{1}{r}}\mult (a^*)^{q_a^*})\gle \varepsilon_2^{\frac{1}{r}}))\underset{\text{(\ref{eq7a})}}{\subseteq}
 \mi{atoms}(\upsilon_1^{\frac{1}{r}}\mult (a^*)^{q_a^*})\cup \mi{qatoms}(\upsilon_1^{\frac{1}{r}}\mult (a^*)^{q_a^*})=
 \mi{atoms}(\upsilon_1)\cup \mi{qatoms}(\upsilon_1)\cup \mi{atoms}(a^*)\cup \mi{qatoms}(a^*)\subseteq \mi{dom}({\mc V}_{\alpha-1})$,
$\mi{atoms}(\mi{reduced}^+((\upsilon_1^{\frac{1}{r}}\mult (a^*)^{q_a^*})\gle \varepsilon_2^{\frac{1}{r}}))\cup
 \mi{qatoms}(\mi{reduced}^+((\upsilon_1^{\frac{1}{r}}\mult (a^*)^{q_a^*})\gle \varepsilon_2^{\frac{1}{r}}))\underset{\text{(\ref{eq7b})}}{\subseteq}
 \mi{atoms}(\varepsilon_2^{\frac{1}{r}})\cup \mi{qatoms}(\varepsilon_2^{\frac{1}{r}})=\mi{atoms}(\varepsilon_2)\cup \mi{qatoms}(\varepsilon_2)\subseteq \mi{dom}({\mc V}_{\alpha-1})$;
by the induction hypothesis for $\alpha-1$, 
$\|\mi{reduced}^-((\upsilon_1^{\frac{1}{r}}\mult (a^*)^{q_a^*})\gle \varepsilon_2^{\frac{1}{r}})\|^{{\mc V}_{\alpha-1}}\underset{\text{(e)}}{<}
 \|\mi{reduced}^+((\upsilon_1^{\frac{1}{r}}\mult (a^*)^{q_a^*})\gle \varepsilon_2^{\frac{1}{r}})\|^{{\mc V}_{\alpha-1}}$;
$\|\varepsilon_2\|^{{\mc V}_{\alpha-1}}\in (0,1)$,
$\|\varepsilon_2^{\frac{1}{r}}\|^{{\mc V}_{\alpha-1}}=\left(\|\varepsilon_2\|^{{\mc V}_{\alpha-1}}\right)^{\frac{1}{r}}\in (0,1)$,
$\|\upsilon_1^{\frac{1}{r}}\mult (a^*)^{q_a^*}\|^{{\mc V}_{\alpha-1}}=\left(\|\upsilon_1\|^{{\mc V}_{\alpha-1}}\right)^{\frac{1}{r}}\fswedge {\mc V}_{\alpha-1}(a^*)^{q_a^*}\underset{\text{(\ref{eq7iiii})}}{<}
 \|\varepsilon_2^{\frac{1}{r}}\|^{{\mc V}_{\alpha-1}}=\left(\|\varepsilon_2\|^{{\mc V}_{\alpha-1}}\right)^{\frac{1}{r}}$,
$\|\upsilon_1\|^{{\mc V}_{\alpha-1}}\in (0,1]$,
$\|\upsilon_1^{\frac{1}{r}}\|^{{\mc V}_{\alpha-1}}=\left(\|\upsilon_1\|^{{\mc V}_{\alpha-1}}\right)^{\frac{1}{r}}\in (0,1]$,
\begin{alignat*}{1}
& {\mc V}_{\alpha-1}(a^*)^{q_a^*}<
  \frac{\left(\|\varepsilon_2\|^{{\mc V}_{\alpha-1}}\right)^{\frac{1}{r}}}
       {\left(\|\upsilon_1\|^{{\mc V}_{\alpha-1}}\right)^{\frac{1}{r}}}=
  \left(\frac{\|\varepsilon_2\|^{{\mc V}_{\alpha-1}}}
             {\|\upsilon_1\|^{{\mc V}_{\alpha-1}}}\right)^{\frac{1}{r}}=
  {\mc V}_{\alpha-1}(a^*)^{v_a^*},
\end{alignat*}
${\mc V}_{\alpha-1}(a^*)\in (0,1)$,
$v_a^*<q_a^*$, which is a contradiction with $q_a^*<v_a^*$.

Case 2.10.1.1.3.3.2.2:
$\delta(\alpha-1)\gle (a^*)^{q_a^*}\in \mi{clo}$.
Then $\mi{atoms}((a^*)^{q_a^*})\cup \mi{qatoms}((a^*)^{q_a^*})\subseteq \mi{dom}({\mc V}_{\alpha-1})$,
$\bigfwedge \mbb{U}_{\alpha-1}={\mc V}_{\alpha-1}(a^*)^{w_a^*}\leq \|(a^*)^{q_a^*}\|^{{\mc V}_{\alpha-1}}={\mc V}_{\alpha-1}(a^*)^{q_a^*}\in \mbb{U}_{\alpha-1}$,
${\mc V}_{\alpha-1}(a^*)\in (0,1)$,
$q_a^*\leq w_a^*$, which is a contradiction with $w_a^*<q_a^*$.

Case 2.10.1.2:
$\delta(\alpha-1)\not\in \mi{atoms}(\varepsilon_1)\cup \mi{qatoms}(\varepsilon_1)$ and $\delta(\alpha-1)\in \mi{atoms}(\varepsilon_2)\cup \mi{qatoms}(\varepsilon_2)$.
Then $\delta(\alpha-1)\not\in \mi{dom}({\mc V}_{\alpha-1})$,
$\delta(\alpha-1)\not\in \mi{atoms}(\varepsilon_1)\cup \mi{qatoms}(\varepsilon_1)\subseteq \mi{dom}({\mc V}_{\alpha-1})\cup \{\delta(\alpha-1)\}$,
$\mi{atoms}(\varepsilon_1)\cup \mi{qatoms}(\varepsilon_1)=(\mi{atoms}(\varepsilon_1)\cup \mi{qatoms}(\varepsilon_1))-\{\delta(\alpha-1)\}\subseteq
                                                          (\mi{dom}({\mc V}_{\alpha-1})\cup \{\delta(\alpha-1)\})-\{\delta(\alpha-1)\}=
                                                          (\mi{dom}({\mc V}_{\alpha-1})-\{\delta(\alpha-1)\})\cup (\{\delta(\alpha-1)\}-\{\delta(\alpha-1)\})=
                                                          \mi{dom}({\mc V}_{\alpha-1})$,
$\varepsilon_2=\upsilon_2\mult \delta(\alpha-1)^r\in \mi{GConj}_{{\mc A}^\gu}^{{\mc L}\cup \tilde{\mbb{W}}^*}$, $\upsilon_2\in \{\gu\}\cup \mi{GConj}_{{\mc A}^\gu}^{{\mc L}\cup \tilde{\mbb{W}}^*}$, $r\in \mbb{Q}^+$,
$\delta(\alpha-1)\not\in \mi{atoms}(\upsilon_2)\cup \mi{qatoms}(\upsilon_2)\subseteq \mi{atoms}(\varepsilon_2)\cup \mi{qatoms}(\varepsilon_2)\subseteq \mi{dom}({\mc V}_{\alpha-1})\cup \{\delta(\alpha-1)\}$,
$\mi{atoms}(\upsilon_2)\cup \mi{qatoms}(\upsilon_2)=(\mi{atoms}(\upsilon_2)\cup \mi{qatoms}(\upsilon_2))-\{\delta(\alpha-1)\}\subseteq 
                                                    (\mi{dom}({\mc V}_{\alpha-1})\cup \{\delta(\alpha-1)\})-\{\delta(\alpha-1)\}=
                                                    \mi{dom}({\mc V}_{\alpha-1})$.
We get three cases for $\diamond\in \{\geql,\gleq,\gle\}$.

Case 2.10.1.2.1:
$\diamond=\geql$.
Then $\mbb{E}_{\alpha-1}=\emptyset$,
$\varepsilon_1\diamond \varepsilon_2=\varepsilon_1\geql \varepsilon_2=\varepsilon_1\geql (\upsilon_2\mult \delta(\alpha-1)^r)\in \mi{clo}$,
$\mi{atoms}(\varepsilon_1)\cup \mi{qatoms}(\varepsilon_1),
 \mi{atoms}(\varepsilon_2)\cup \mi{qatoms}(\varepsilon_2)=\mi{atoms}(\upsilon_2\mult \delta(\alpha-1)^r)\cup \mi{qatoms}(\upsilon_2\mult \delta(\alpha-1)^r)\subseteq \mi{dom}({\mc V}_\alpha)$,
$\varepsilon_2\geql \varepsilon_1=(\upsilon_2\mult \delta(\alpha-1)^r)\geql \varepsilon_1\underset{\text{(\ref{eq8b})}}{\in} \mi{clo}$;
we get from Case 2.10.1.1.1 for $\varepsilon_2$, $\upsilon_2$, and $\varepsilon_1$ that 
$\|\varepsilon_1\|^{{\mc V}_\alpha}=\|\varepsilon_2\|^{{\mc V}_\alpha}=\|\upsilon_2\mult \delta(\alpha-1)^r\|^{{\mc V}_\alpha}$;
(c) holds.

Case 2.10.1.2.2:
$\diamond=\gleq$.
Then $\varepsilon_1\diamond \varepsilon_2=\varepsilon_1\gleq \varepsilon_2=\varepsilon_1\gleq (\upsilon_2\mult \delta(\alpha-1)^r)\in \mi{clo}$,
$\mi{atoms}(\varepsilon_1)\cup \mi{qatoms}(\varepsilon_1), \mi{atoms}(\upsilon_2)\cup \mi{qatoms}(\upsilon_2)\subseteq \mi{dom}({\mc V}_{\alpha-1})$,
$\varepsilon_1\in \{\gu\}\cup \mi{GConj}_{{\mc A}^\gu}^{{\mc L}\cup \tilde{\mbb{W}}^*}$,
$\mi{atoms}(\varepsilon_1)\cup \mi{tcons}(\varepsilon_1)\cup \mi{qatoms}(\varepsilon_1)\subseteq {\mc A}^\gu=\mi{atoms}(\mbb{S})\cup \{\gu\}\cup (\mi{tcons}(\mbb{S})\cap \overline{C}_{\mc L})\cup \mi{qatoms}(\mbb{S})$;
there exist $\{l_0,\dots,l_n\}\subseteq \mbb{S}$ being guarded with respect to $\mbb{S}$,
$\langle l_0\rangle,\dots,\langle l_n\rangle\in \langle \mbb{S}\rangle$, $r_0,\dots,r_n\in \mbb{Q}^+$ satisfying 
$\varepsilon_1\gleq (\upsilon_2\mult \delta(\alpha-1)^r)=\mi{reduced}(\bigmult_{i=0}^n \langle l_i\rangle^{r_i})\in \mi{clo}$;
$\delta(\alpha-1)\in \mi{atoms}(\mbb{S})\cup \mi{qatoms}(\mbb{S})$,
$\mi{atoms}(\varepsilon_1)\cup \mi{qatoms}(\varepsilon_1)\cup \mi{atoms}(\delta(\alpha-1))\cup \mi{qatoms}(\delta(\alpha-1))\subseteq 
 \mi{atoms}(\mi{reduced}(\bigmult_{i=0}^n \langle l_i\rangle^{r_i}))\cup \mi{qatoms}(\mi{reduced}(\bigmult_{i=0}^n \langle l_i\rangle^{r_i}))\underset{\text{(\ref{eq7g})}}{\subseteq}
 \mi{atoms}(\bigmult_{i=0}^n \langle l_i\rangle^{r_i})\cup \mi{qatoms}(\bigmult_{i=0}^n \langle l_i\rangle^{r_i})=
 \mi{atoms}(l_0,\dots,l_n)\cup \mi{qatoms}(l_0,\dots,l_n)$,
$\{\gz\gle a \,|\, a\in \mi{atoms}(\varepsilon_1)\cup \mi{qatoms}(\varepsilon_1)\cup \mi{atoms}(\delta(\alpha-1))\cup \mi{qatoms}(\delta(\alpha-1))\}\subseteq 
 \{\gz\gle a \,|\, a\in \mi{atoms}(l_0,\dots,l_n)\cup \mi{qatoms}(l_0,\dots,l_n)\}\subseteq \mbb{S}$,
$\gz\gle \delta(\alpha-1)\in \mbb{S}$;
for all $c\in \mi{tcons}(\varepsilon_1)\subseteq \{\gu\}\cup (\mi{tcons}(\mbb{S})\cap \overline{C}_{\mc L})\subseteq \mi{dom}({\mc V}_{\alpha-1})$,
either $c=\gu$, ${\mc V}_{\alpha-1}(c)={\mc V}_{\alpha-1}(\gu)=1$,
or $c\in \mi{tcons}(\mbb{S})\cap \overline{C}_{\mc L}$, ${\mc V}_{\alpha-1}(c)=\underline{c}\in C_{\mc L}\subseteq (0,1)$;
${\mc V}_{\alpha-1}(c)\in (0,1]$;
for all $a\in \mi{atoms}(\varepsilon_1)\cup \mi{qatoms}(\varepsilon_1)\subseteq \mi{dom}({\mc V}_{\alpha-1})$,
$\gz\gle a\in \mbb{S}$, 
$\gz\gle a\in \langle \mbb{S}\rangle$,
$\mi{dom}({\mc V}_{\alpha-1})=\mi{tcons}(\mbb{S})\cup \delta[\alpha-1]$,
$a\in \delta[\alpha-1]$;
by the induction hypothesis for $\alpha-1$, ${\mc V}_{\alpha-1}(a)\underset{\text{(g)}}{\in} (0,1]$;
$\|\varepsilon_1\|^{{\mc V}_{\alpha-1}}\in (0,1]$;
$\delta(\alpha-1)\in \mi{GConj}_{{\mc A}^\gu}^{{\mc L}\cup \tilde{\mbb{W}}^*}$,
$\delta(\alpha-1)\gleq \gu\underset{\text{(\ref{eq8aaaaz})}}{\in} \mbb{S}$,
${\mc A}^\gu=\mi{atoms}(\mbb{S})\cup \{\gu\}\cup (\mi{tcons}(\mbb{S})\cap \overline{C}_{\mc L})\cup \mi{qatoms}(\mbb{S})\subseteq
             \mi{GAtom}_{{\mc L}\cup \tilde{\mbb{W}}^*}\cup \{\gu\}\cup \overline{C}_{\mc L}\cup \mi{GQAtom}_{{\mc L}\cup \tilde{\mbb{W}}^*}$,
$\delta(\alpha-1)\gleq \gu\in \mi{GOrdLit}_{{\mc A}^\gu}^{{\mc L}\cup \tilde{\mbb{W}}^*}\subseteq
                              \mi{GOrdLit}_{\mi{GAtom}_{{\mc L}\cup \tilde{\mbb{W}}^*}\cup \{\gu\}\cup \overline{C}_{\mc L}\cup \mi{GQAtom}_{{\mc L}\cup \tilde{\mbb{W}}^*}}^{{\mc L}\cup \tilde{\mbb{W}}^*}$;
$\delta(\alpha-1)\gleq \gu$ is not a contradiction; 
$\delta(\alpha-1)\gleq \gu$ is a tautology of the allowed form; 
$\{\delta(\alpha-1)\gleq \gu\}\subseteq \mbb{S}$ is guarded with respect to $\mbb{S}$;
$\delta(\alpha-1)\gleq \gu\in \langle \mbb{S}\rangle$,
$\delta(\alpha-1)\gleq \gu=\mi{reduced}(\delta(\alpha-1)\gleq \gu)\in \mi{clo}$, 
$(\delta(\alpha-1)\gleq \gu)^r=\delta(\alpha-1)^r\gleq \gu\underset{\text{(\ref{eq8d})}}{\in} \mi{clo}$,
$\delta(\alpha-1)^r\in \mi{GConj}_{{\mc A}^\gu}^{{\mc L}\cup \tilde{\mbb{W}}^*}$,
$(\mi{atoms}(\varepsilon_1)\cup (\mi{tcons}(\varepsilon_1)\cap \overline{C}_{\mc L})\cup \mi{qatoms}(\varepsilon_1))\cap 
 (\mi{atoms}(\upsilon_2)\cup (\mi{tcons}(\upsilon_2)\cap \overline{C}_{\mc L})\cup \mi{qatoms}(\upsilon_2))=
 (\mi{atoms}(\varepsilon_1)\cup (\mi{tcons}(\varepsilon_1)\cap \overline{C}_{\mc L})\cup \mi{qatoms}(\varepsilon_1))\cap
 (\mi{atoms}(\upsilon_2\mult \delta(\alpha-1)^r)\cup (\mi{tcons}(\upsilon_2\mult \delta(\alpha-1)^r)\cap \overline{C}_{\mc L})\cup \mi{qatoms}(\upsilon_2\mult \delta(\alpha-1)^r))=
 (\mi{atoms}(\varepsilon_1)\cup (\mi{tcons}(\varepsilon_1)\cap \overline{C}_{\mc L})\cup \mi{qatoms}(\varepsilon_1))\cap
 (\mi{atoms}(\upsilon_2)\cup \mi{atoms}(\delta(\alpha-1)^r)\cup ((\mi{tcons}(\upsilon_2)\cup \mi{tcons}(\delta(\alpha-1)^r))\cap \overline{C}_{\mc L})\cup \mi{qatoms}(\upsilon_2)\cup \mi{qatoms}(\delta(\alpha-1)^r))\overset{\text{(\ref{eq8aaa})}}{=\!\!=} \emptyset$,
\begin{alignat*}{1}
& \mi{reduced}((\varepsilon_1\gleq (\upsilon_2\mult \delta(\alpha-1)^r))\mult (\delta(\alpha-1)^r\gleq \gu))= \\
& \mi{reduced}((\varepsilon_1\mult \delta(\alpha-1)^r)\gleq (\upsilon_2\mult \delta(\alpha-1)^r))\overset{\text{(\ref{eq7h})}}{=\!\!=} \\
& \mi{reduced}(\varepsilon_1\gleq \upsilon_2)\overset{\text{(\ref{eq7ggg})}}{=\!\!=} \varepsilon_1\gleq \upsilon_2\underset{\text{(\ref{eq8c})}}{\in} \mi{clo};
\end{alignat*}
by the induction hypothesis for $\alpha-1$, $\|\varepsilon_1\|^{{\mc V}_{\alpha-1}}\underset{\text{(d)}}{\leq} \|\upsilon_2\|^{{\mc V}_{\alpha-1}}$;
$((\varepsilon_1\gleq (\upsilon_2\mult \delta(\alpha-1)^r))^{\frac{1}{r}}=\varepsilon_1^{\frac{1}{r}}\gleq (\upsilon_2^{\frac{1}{r}}\mult \delta(\alpha-1)^{\frac{r}{r}})=
 \varepsilon_1^{\frac{1}{r}}\gleq (\upsilon_2^{\frac{1}{r}}\mult \delta(\alpha-1))\underset{\text{(\ref{eq8d})}}{\in} \mi{clo}$.
We get two cases for $\|\varepsilon_1\|^{{\mc V}_{\alpha-1}}$ and $\|\upsilon_2\|^{{\mc V}_{\alpha-1}}$.

Case 2.10.1.2.2.1:
$\|\varepsilon_1\|^{{\mc V}_{\alpha-1}}<\|\upsilon_2\|^{{\mc V}_{\alpha-1}}\leq {\mc V}_{\alpha-1}(\gu)=1$.
Then $\mi{atoms}(\varepsilon_1)\cup \mi{qatoms}(\varepsilon_1), \mi{atoms}(\upsilon_2)\cup \mi{qatoms}(\upsilon_2)\subseteq \mi{dom}({\mc V}_{\alpha-1})$,
$\varepsilon_1\neq \gu$,
$\varepsilon_1\in \mi{GConj}_{{\mc A}^\gu}^{{\mc L}\cup \tilde{\mbb{W}}^*}$,
$\mi{atoms}(\varepsilon_1)\cup \mi{tcons}(\varepsilon_1)\cup \mi{qatoms}(\varepsilon_1)\subseteq {\mc A}^\gu=\mi{atoms}(\mbb{S})\cup \{\gu\}\cup (\mi{tcons}(\mbb{S})\cap \overline{C}_{\mc L})\cup \mi{qatoms}(\mbb{S})$,
$\mi{tcons}(\varepsilon_1)\subseteq \mi{tcons}(\mbb{S})\cap \overline{C}_{\mc L}\subseteq \mi{dom}({\mc V}_{\alpha-1})$, 
$\mi{atoms}(\varepsilon_1)\cup \mi{tcons}(\varepsilon_1)\cup \mi{qatoms}(\varepsilon_1)\subseteq \mi{atoms}(\mbb{S})\cup (\mi{tcons}(\mbb{S})\cap \overline{C}_{\mc L})\cup \mi{qatoms}(\mbb{S})$,
$\|\varepsilon_1\|^{{\mc V}_{\alpha-1}}, \|\upsilon_2\|^{{\mc V}_{\alpha-1}}\in (0,1]$,
$\|\varepsilon_1\|^{{\mc V}_{\alpha-1}}, \left(\frac{\|\varepsilon_1\|^{{\mc V}_{\alpha-1}}}
                                                    {\|\upsilon_2\|^{{\mc V}_{\alpha-1}}}\right)^{\frac{1}{r}}\in (0,1)$;
there exists $a^*\in \mi{atoms}(\varepsilon_1)\cup \mi{tcons}(\varepsilon_1)\cup \mi{qatoms}(\varepsilon_1)\subseteq 
                     \mi{dom}({\mc V}_{\alpha-1})\cap (\mi{atoms}(\mbb{S})\cup (\mi{tcons}(\mbb{S})\cap \overline{C}_{\mc L})\cup \mi{qatoms}(\mbb{S}))$ satisfying ${\mc V}_{\alpha-1}(a^*)\in (0,1)$;
there exists $v_a^*\in \mbb{R}^+$ satisfying $\left(\frac{\|\varepsilon_1\|^{{\mc V}_{\alpha-1}}}
                                                         {\|\upsilon_2\|^{{\mc V}_{\alpha-1}}}\right)^{\frac{1}{r}}={\mc V}_{\alpha-1}(a^*)^{v_a^*}\in (0,1)$;
$\mbb{E}_{\alpha-1}=\emptyset$.
We get two cases for $\left(\frac{\|\varepsilon_1\|^{{\mc V}_{\alpha-1}}}
                                 {\|\upsilon_2\|^{{\mc V}_{\alpha-1}}}\right)^{\frac{1}{r}}\in (0,1)$ and $\bigfvee \mbb{DE}_{\alpha-1}\underset{\text{(\ref{eq8j}b)}}{\in} [0,1]$.

Case 2.10.1.2.2.1.1:
$\left(\frac{\|\varepsilon_1\|^{{\mc V}_{\alpha-1}}}
            {\|\upsilon_2\|^{{\mc V}_{\alpha-1}}}\right)^{\frac{1}{r}}\leq \bigfvee \mbb{DE}_{\alpha-1}$.
Then $\mbb{E}_{\alpha-1}=\emptyset$,
$\mi{atoms}(\varepsilon_1)\cup \mi{qatoms}(\varepsilon_1), \mi{atoms}(\upsilon_2)\cup \mi{qatoms}(\upsilon_2)\subseteq \mi{dom}({\mc V}_{\alpha-1})\subseteq \mi{dom}({\mc V}_\alpha)$,
$\mi{atoms}(\varepsilon_2)\cup \mi{qatoms}(\varepsilon_2)\subseteq \mi{dom}({\mc V}_\alpha)$,
$\|\upsilon_2\|^{{\mc V}_{\alpha-1}}\in (0,1]$,
\begin{alignat*}{1}
& \left(\frac{\|\varepsilon_1\|^{{\mc V}_{\alpha-1}}}
             {\|\upsilon_2\|^{{\mc V}_{\alpha-1}}}\right)^{\frac{1}{r}}\leq \bigfvee \mbb{DE}_{\alpha-1}\underset{\text{(\ref{eq8j}b)}}{\leq} {\mc V}_\alpha(\delta(\alpha-1))=\sigma_{\alpha-1}, \\[1mm]
& \|\varepsilon_1\|^{{\mc V}_\alpha}\overset{\text{(b)}}{=\!\!=} \|\varepsilon_1\|^{{\mc V}_{\alpha-1}}=
  \|\upsilon_2\|^{{\mc V}_{\alpha-1}}\fswedge \frac{\|\varepsilon_1\|^{{\mc V}_{\alpha-1}}}
                                                   {\|\upsilon_2\|^{{\mc V}_{\alpha-1}}}=
  \left(\|\upsilon_2\|^{{\mc V}_{\alpha-1}}\right)^{\frac{r}{r}}\fswedge \left(\frac{\|\varepsilon_1\|^{{\mc V}_{\alpha-1}}}
                                                                                    {\|\upsilon_2\|^{{\mc V}_{\alpha-1}}}\right)^{\frac{r}{r}}\leq \\
& \|\varepsilon_2\|^{{\mc V}_\alpha}=\|\upsilon_2\mult \delta(\alpha-1)^r\|^{{\mc V}_\alpha}=
  \|\upsilon_2\|^{{\mc V}_\alpha}\fswedge {\mc V}_\alpha(\delta(\alpha-1))^r\overset{\text{(b)}}{=\!\!=}
  \|\upsilon_2\|^{{\mc V}_{\alpha-1}}\fswedge {\mc V}_\alpha(\delta(\alpha-1))^r= \\
& \left(\|\upsilon_2\|^{{\mc V}_{\alpha-1}}\right)^{\frac{r}{r}}\fswedge {\mc V}_\alpha(\delta(\alpha-1))^r;
\end{alignat*}
(d) holds.

Case 2.10.1.2.2.1.2:
$\bigfvee \mbb{DE}_{\alpha-1}<\left(\frac{\|\varepsilon_1\|^{{\mc V}_{\alpha-1}}}
                                         {\|\upsilon_2\|^{{\mc V}_{\alpha-1}}}\right)^{\frac{1}{r}}$.
Then $\bigfvee \mbb{DE}_{\alpha-1}\in [0,1]$,
$\left(\frac{\|\varepsilon_1\|^{{\mc V}_{\alpha-1}}}
            {\|\upsilon_2\|^{{\mc V}_{\alpha-1}}}\right)^{\frac{1}{r}}\in (0,1)$,
$\bigfvee \mbb{DE}_{\alpha-1}\in [0,1)$.
We get two cases for $\bigfvee \mbb{DE}_{\alpha-1}\in [0,1)$.

Case 2.10.1.2.2.1.2.1:
$\bigfvee \mbb{DE}_{\alpha-1}=0$.
Then $a^*\in \mi{atoms}(\varepsilon_1)\cup \mi{tcons}(\varepsilon_1)\cup \mi{qatoms}(\varepsilon_1)\subseteq 
             \mi{dom}({\mc V}_{\alpha-1})\cap (\mi{atoms}(\mbb{S})\cup (\mi{tcons}(\mbb{S})\cap \overline{C}_{\mc L})\cup \mi{qatoms}(\mbb{S}))$,
${\mc V}_{\alpha-1}(a^*)\in (0,1)$,
$\mi{atoms}(\upsilon_2)\cup \mi{qatoms}(\upsilon_2)\subseteq \mi{dom}({\mc V}_{\alpha-1})$,
$\|\upsilon_2\|^{{\mc V}_{\alpha-1}}\in (0,1]$,
\begin{equation*}
\left(\frac{\|\varepsilon_1\|^{{\mc V}_{\alpha-1}}}
           {\|\upsilon_2\|^{{\mc V}_{\alpha-1}}}\right)^{\frac{1}{r}}={\mc V}_{\alpha-1}(a^*)^{v_a^*}\in (0,1),
\end{equation*}
$v_a^*\in \mbb{R}^+$;
there exists $q_a^*\in \mbb{Q}^+$ satisfying $v_a^*<q_a^*$;
$(a^*)^{q_a^*}\in \mi{GConj}_{{\mc A}^\gu}^{{\mc L}\cup \tilde{\mbb{W}}^*}$,
$\mi{atoms}((a^*)^{q_a^*})\cup \mi{qatoms}((a^*)^{q_a^*})=\mi{atoms}(a^*)\cup \mi{qatoms}(a^*)\subseteq \{a^*\}\subseteq \mi{dom}({\mc V}_{\alpha-1})$,
$\delta(\alpha-1)\in \mi{atoms}(\mbb{S})\cup \mi{qatoms}(\mbb{S})$,
$\delta(\alpha-1)\in \mi{GConj}_{{\mc A}^\gu}^{{\mc L}\cup \tilde{\mbb{W}}^*}$,
$\delta(\alpha-1)\not\in \mi{dom}({\mc V}_{\alpha-1})\supseteq \mi{atoms}(a^*)\cup \mi{qatoms}(a^*)$,
$\delta(\alpha-1)\neq a^*$,
$(\mi{atoms}(\delta(\alpha-1))\cup \mi{tcons}(\delta(\alpha-1))\cup \mi{qatoms}(\delta(\alpha-1)))\cap (\mi{atoms}((a^*)^{q_a^*})\cup \mi{tcons}((a^*)^{q_a^*})\cup \mi{qatoms}((a^*)^{q_a^*}))=
 \{\delta(\alpha-1)\}\cap \{a^*\}=\emptyset$,
$\delta(\alpha-1)\not\in \mi{tcons}(S)\cap \overline{C}_{\mc L}$,
$\delta(\alpha-1)\not\in \mi{GConj}_{\mi{tcons}(S)\cap \overline{C}_{\mc L}}^{\mc L}$;
by (\ref{eq8l}b) for $(a^*)^{q_a^*}$ and $\delta(\alpha-1)$, either $(a^*)^{q_a^*}\gleq \delta(\alpha-1)\in \mbb{S}$ or $\delta(\alpha-1)\gle (a^*)^{q_a^*}\in \mbb{S}$;
${\mc A}^\gu=\mi{atoms}(\mbb{S})\cup \{\gu\}\cup (\mi{tcons}(\mbb{S})\cap \overline{C}_{\mc L})\cup \mi{qatoms}(\mbb{S})\subseteq
             \mi{GAtom}_{{\mc L}\cup \tilde{\mbb{W}}^*}\cup \{\gu\}\cup \overline{C}_{\mc L}\cup \mi{GQAtom}_{{\mc L}\cup \tilde{\mbb{W}}^*}$,
$(a^*)^{q_a^*}\gleq \delta(\alpha-1), \delta(\alpha-1)\gle (a^*)^{q_a^*}\in \mi{GOrdLit}_{{\mc A}^\gu}^{{\mc L}\cup \tilde{\mbb{W}}^*}\subseteq
                                                                            \mi{GOrdLit}_{\mi{GAtom}_{{\mc L}\cup \tilde{\mbb{W}}^*}\cup \{\gu\}\cup \overline{C}_{\mc L}\cup \mi{GQAtom}_{{\mc L}\cup \tilde{\mbb{W}}^*}}^{{\mc L}\cup \tilde{\mbb{W}}^*}$,
$\delta(\alpha-1), (a^*)^{q_a^*}\not\in \{\gz,\gu\}$,
$\delta(\alpha-1)\not\sqsubseteq (a^*)^{q_a^*}$;
$(a^*)^{q_a^*}\gleq \delta(\alpha-1)$ and $\delta(\alpha-1)\gle (a^*)^{q_a^*}$ are not contradictions and tautologies;
$\gz\gle \delta(\alpha-1)\in \mbb{S}$,
$\{\gz\gle a \,|\, a\in \mi{atoms}(\varepsilon_1)\cup \mi{qatoms}(\varepsilon_1)\}\subseteq \mbb{S}$;
if $a^*\in \mi{atoms}(\varepsilon_1)\cup \mi{qatoms}(\varepsilon_1)$, $\gz\gle a^*\in \mbb{S}$;
either $\{(a^*)^{q_a^*}\gleq \delta(\alpha-1)\}\subseteq \mbb{S}$ is guarded with respect to $\mbb{S}$,
or $\{\delta(\alpha-1)\gle (a^*)^{q_a^*}\}\subseteq \mbb{S}$ is guarded with respect to $\mbb{S}$;
either $(a^*)^{q_a^*}\gleq \delta(\alpha-1)\in \langle \mbb{S}\rangle$ or $\delta(\alpha-1)\gle (a^*)^{q_a^*}\in \langle \mbb{S}\rangle$,
either $(a^*)^{q_a^*}\gleq \delta(\alpha-1)=\mi{reduced}((a^*)^{q_a^*}\gleq \delta(\alpha-1))\in \mi{clo}$
or $\delta(\alpha-1)\gle (a^*)^{q_a^*}=\mi{reduced}(\delta(\alpha-1)\gle (a^*)^{q_a^*})\in \mi{clo}$.
We get two cases for $(a^*)^{q_a^*}\gleq \delta(\alpha-1)$ and $\delta(\alpha-1)\gle (a^*)^{q_a^*}$.

Case 2.10.1.2.2.1.2.1.1:
$(a^*)^{q_a^*}\gleq \delta(\alpha-1)\in \mi{clo}$.
Then $\mi{atoms}((a^*)^{q_a^*})\cup \mi{qatoms}((a^*)^{q_a^*})\subseteq \mi{dom}({\mc V}_{\alpha-1})$,
$\|(a^*)^{q_a^*}\|^{{\mc V}_{\alpha-1}}={\mc V}_{\alpha-1}(a^*)^{q_a^*}\in \mbb{DE}_{\alpha-1}$,
${\mc V}_{\alpha-1}(a^*)\in (0,1)$,
$\|(a^*)^{q_a^*}\|^{{\mc V}_{\alpha-1}}={\mc V}_{\alpha-1}(a^*)^{q_a^*}\in (0,1)$, which is a contradiction with $\|(a^*)^{q_a^*}\|^{{\mc V}_{\alpha-1}}=\bigfvee \mbb{DE}_{\alpha-1}=0$.

Case 2.10.1.2.2.1.2.1.2:
$\delta(\alpha-1)\gle (a^*)^{q_a^*}\in \mi{clo}$.
Then $\varepsilon_1^{\frac{1}{r}}\gleq (\upsilon_2^{\frac{1}{r}}\mult \delta(\alpha-1))\in \mi{clo}$,
\begin{alignat*}{1}
& \mi{reduced}((\varepsilon_1^{\frac{1}{r}}\gleq (\upsilon_2^{\frac{1}{r}}\mult \delta(\alpha-1)))\mult (\delta(\alpha-1)\gle (a^*)^{q_a^*}))= \\
& \mi{reduced}((\varepsilon_1^{\frac{1}{r}}\mult \delta(\alpha-1))\gle (\upsilon_2^{\frac{1}{r}}\mult (a^*)^{q_a^*}\mult \delta(\alpha-1)))\overset{\text{(\ref{eq7h})}}{=\!\!=} \\
& \mi{reduced}(\varepsilon_1^{\frac{1}{r}}\gle (\upsilon_2^{\frac{1}{r}}\mult (a^*)^{q_a^*}))= \\
& \mi{reduced}^-(\varepsilon_1^{\frac{1}{r}}\gle (\upsilon_2^{\frac{1}{r}}\mult (a^*)^{q_a^*}))\gle
  \mi{reduced}^+(\varepsilon_1^{\frac{1}{r}}\gle (\upsilon_2^{\frac{1}{r}}\mult (a^*)^{q_a^*}))\underset{\text{(\ref{eq8c})}}{\in} \mi{clo},
\end{alignat*}
$\mi{atoms}(\upsilon_2)\cup \mi{qatoms}(\upsilon_2), \mi{atoms}(a^*)\cup \mi{qatoms}(a^*)\subseteq \mi{dom}({\mc V}_{\alpha-1})$,
$\mi{atoms}(\mi{reduced}^-(\varepsilon_1^{\frac{1}{r}}\gle (\upsilon_2^{\frac{1}{r}}\mult (a^*)^{q_a^*})))\cup\linebreak[4]
 \mi{qatoms}(\mi{reduced}^-(\varepsilon_1^{\frac{1}{r}}\gle (\upsilon_2^{\frac{1}{r}}\mult (a^*)^{q_a^*})))\underset{\text{(\ref{eq7a})}}{\subseteq}
 \mi{atoms}(\varepsilon_1^{\frac{1}{r}})\cup \mi{qatoms}(\varepsilon_1^{\frac{1}{r}})=\mi{atoms}(\varepsilon_1)\cup \mi{qatoms}(\varepsilon_1)\subseteq \mi{dom}({\mc V}_{\alpha-1})$,
$\mi{atoms}(\mi{reduced}^+(\varepsilon_1^{\frac{1}{r}}\gle (\upsilon_2^{\frac{1}{r}}\mult (a^*)^{q_a^*})))\cup
 \mi{qatoms}(\mi{reduced}^+(\varepsilon_1^{\frac{1}{r}}\gle (\upsilon_2^{\frac{1}{r}}\mult (a^*)^{q_a^*})))\underset{\text{(\ref{eq7b})}}{\subseteq}
 \mi{atoms}(\upsilon_2^{\frac{1}{r}}\mult (a^*)^{q_a^*})\cup \mi{qatoms}(\upsilon_2^{\frac{1}{r}}\mult (a^*)^{q_a^*})=
 \mi{atoms}(\upsilon_2)\cup \mi{qatoms}(\upsilon_2)\cup \mi{atoms}(a^*)\cup \mi{qatoms}(a^*)\subseteq \mi{dom}({\mc V}_{\alpha-1})$;
by the induction hypothesis for $\alpha-1$, 
$\|\mi{reduced}^-(\varepsilon_1^{\frac{1}{r}}\gle (\upsilon_2^{\frac{1}{r}}\mult (a^*)^{q_a^*}))\|^{{\mc V}_{\alpha-1}}\underset{\text{(e)}}{<}
 \|\mi{reduced}^+(\varepsilon_1^{\frac{1}{r}}\gle (\upsilon_2^{\frac{1}{r}}\mult (a^*)^{q_a^*}))\|^{{\mc V}_{\alpha-1}}$;
$\|\varepsilon_1\|^{{\mc V}_{\alpha-1}}, \|\upsilon_2\|^{{\mc V}_{\alpha-1}}\in (0,1]$,
$\|\varepsilon_1^{\frac{1}{r}}\|^{{\mc V}_{\alpha-1}}=\left(\|\varepsilon_1\|^{{\mc V}_{\alpha-1}}\right)^{\frac{1}{r}}\in (0,1]$,
$\|\upsilon_2^{\frac{1}{r}}\|^{{\mc V}_{\alpha-1}}=\left(\|\upsilon_2\|^{{\mc V}_{\alpha-1}}\right)^{\frac{1}{r}}\in (0,1]$,
$\|\varepsilon_1^{\frac{1}{r}}\|^{{\mc V}_{\alpha-1}}=\left(\|\varepsilon_1\|^{{\mc V}_{\alpha-1}}\right)^{\frac{1}{r}}\underset{\text{(\ref{eq7iiii})}}{<}
 \|\upsilon_2^{\frac{1}{r}}\mult (a^*)^{q_a^*}\|^{{\mc V}_{\alpha-1}}=\left(\|\upsilon_2\|^{{\mc V}_{\alpha-1}}\right)^{\frac{1}{r}}\fswedge {\mc V}_{\alpha-1}(a^*)^{q_a^*}$,
$\frac{\left(\|\varepsilon_1\|^{{\mc V}_{\alpha-1}}\right)^{\frac{1}{r}}}
      {\left(\|\upsilon_2\|^{{\mc V}_{\alpha-1}}\right)^{\frac{1}{r}}}=\left(\frac{\|\varepsilon_1\|^{{\mc V}_{\alpha-1}}}
                                                                                  {\|\upsilon_2\|^{{\mc V}_{\alpha-1}}}\right)^{\frac{1}{r}}={\mc V}_{\alpha-1}(a^*)^{v_a^*}<
 {\mc V}_{\alpha-1}(a^*)^{q_a^*}$,
${\mc V}_{\alpha-1}(a^*)\in (0,1)$,
$q_a^*<v_a^*$, which is a contradiction with $v_a^*<q_a^*$.

Case 2.10.1.2.2.1.2.2:
$\bigfvee \mbb{DE}_{\alpha-1}\in (0,1)$.
Then $a^*\in \mi{atoms}(\varepsilon_1)\cup \mi{tcons}(\varepsilon_1)\cup \mi{qatoms}(\varepsilon_1)\subseteq 
             \mi{dom}({\mc V}_{\alpha-1})\cap (\mi{atoms}(\mbb{S})\cup (\mi{tcons}(\mbb{S})\cap \overline{C}_{\mc L})\cup \mi{qatoms}(\mbb{S}))$,
${\mc V}_{\alpha-1}(a^*)\in (0,1)$;
there exists $w_a^*\in \mbb{R}^+$ satisfying $\bigfvee \mbb{DE}_{\alpha-1}={\mc V}_{\alpha-1}(a^*)^{w_a^*}\in (0,1)$;
$\mi{atoms}(\upsilon_2)\cup \mi{qatoms}(\upsilon_2)\subseteq \mi{dom}({\mc V}_{\alpha-1})$,
$\|\upsilon_2\|^{{\mc V}_{\alpha-1}}\in (0,1]$,
\begin{equation*}
\bigfvee \mbb{DE}_{\alpha-1}={\mc V}_{\alpha-1}(a^*)^{w_a^*}<\left(\frac{\|\varepsilon_1\|^{{\mc V}_{\alpha-1}}}
                                                                        {\|\upsilon_2\|^{{\mc V}_{\alpha-1}}}\right)^{\frac{1}{r}}={\mc V}_{\alpha-1}(a^*)^{v_a^*}\in (0,1),
\end{equation*}
$v_a^*\in \mbb{R}^+$,
$v_a^*<w_a^*$;
there exists $q_a^*\in \mbb{Q}^+$ satisfying $v_a^*<q_a^*<w_a^*$;
$(a^*)^{q_a^*}\in \mi{GConj}_{{\mc A}^\gu}^{{\mc L}\cup \tilde{\mbb{W}}^*}$,
$\mi{atoms}((a^*)^{q_a^*})\cup \mi{qatoms}((a^*)^{q_a^*})\subseteq \{a^*\}\subseteq \mi{dom}({\mc V}_{\alpha-1})$,
$\delta(\alpha-1)\in \mi{atoms}(\mbb{S})\cup \mi{qatoms}(\mbb{S})$,
$\delta(\alpha-1)\in \mi{GConj}_{{\mc A}^\gu}^{{\mc L}\cup \tilde{\mbb{W}}^*}$,
$\delta(\alpha-1)\not\in \mi{dom}({\mc V}_{\alpha-1})\supseteq \mi{atoms}(a^*)\cup \mi{qatoms}(a^*)$,
$\delta(\alpha-1)\neq a^*$,
$(\mi{atoms}(\delta(\alpha-1))\cup \mi{tcons}(\delta(\alpha-1))\cup \mi{qatoms}(\delta(\alpha-1)))\cap (\mi{atoms}((a^*)^{q_a^*})\cup \mi{tcons}((a^*)^{q_a^*})\cup \mi{qatoms}((a^*)^{q_a^*}))=
 \{\delta(\alpha-1)\}\cap \{a^*\}=\emptyset$,
$\delta(\alpha-1)\not\in \mi{tcons}(S)\cap \overline{C}_{\mc L}$,
$\delta(\alpha-1)\not\in \mi{GConj}_{\mi{tcons}(S)\cap \overline{C}_{\mc L}}^{\mc L}$;
by (\ref{eq8l}b) for $(a^*)^{q_a^*}$ and $\delta(\alpha-1)$, either $(a^*)^{q_a^*}\gleq \delta(\alpha-1)\in \mbb{S}$ or $\delta(\alpha-1)\gle (a^*)^{q_a^*}\in \mbb{S}$;
${\mc A}^\gu=\mi{atoms}(\mbb{S})\cup \{\gu\}\cup (\mi{tcons}(\mbb{S})\cap \overline{C}_{\mc L})\cup \mi{qatoms}(\mbb{S})\subseteq
             \mi{GAtom}_{{\mc L}\cup \tilde{\mbb{W}}^*}\cup \{\gu\}\cup \overline{C}_{\mc L}\cup \mi{GQAtom}_{{\mc L}\cup \tilde{\mbb{W}}^*}$,
$(a^*)^{q_a^*}\gleq \delta(\alpha-1), \delta(\alpha-1)\gle (a^*)^{q_a^*}\in \mi{GOrdLit}_{{\mc A}^\gu}^{{\mc L}\cup \tilde{\mbb{W}}^*}\subseteq
                                                                            \mi{GOrdLit}_{\mi{GAtom}_{{\mc L}\cup \tilde{\mbb{W}}^*}\cup \{\gu\}\cup \overline{C}_{\mc L}\cup \mi{GQAtom}_{{\mc L}\cup \tilde{\mbb{W}}^*}}^{{\mc L}\cup \tilde{\mbb{W}}^*}$,
$\delta(\alpha-1), (a^*)^{q_a^*}\not\in \{\gz,\gu\}$,
$\delta(\alpha-1)\not\sqsubseteq (a^*)^{q_a^*}$;
$(a^*)^{q_a^*}\gleq \delta(\alpha-1)$ and $\delta(\alpha-1)\gle (a^*)^{q_a^*}$ are not contradictions and tautologies;
$\gz\gle \delta(\alpha-1)\in \mbb{S}$,
$\{\gz\gle a \,|\, a\in \mi{atoms}(\varepsilon_1)\cup \mi{qatoms}(\varepsilon_1)\}\subseteq \mbb{S}$;
if $a^*\in \mi{atoms}(\varepsilon_1)\cup \mi{qatoms}(\varepsilon_1)$, $\gz\gle a^*\in \mbb{S}$;
either $\{(a^*)^{q_a^*}\gleq \delta(\alpha-1)\}\subseteq \mbb{S}$ is guarded with respect to $\mbb{S}$,
or $\{\delta(\alpha-1)\gle (a^*)^{q_a^*}\}\subseteq \mbb{S}$ is guarded with respect to $\mbb{S}$;
either $(a^*)^{q_a^*}\gleq \delta(\alpha-1)\in \langle \mbb{S}\rangle$ or $\delta(\alpha-1)\gle (a^*)^{q_a^*}\in \langle \mbb{S}\rangle$,
either $(a^*)^{q_a^*}\gleq \delta(\alpha-1)=\mi{reduced}((a^*)^{q_a^*}\gleq \delta(\alpha-1))\in \mi{clo}$
or $\delta(\alpha-1)\gle (a^*)^{q_a^*}=\mi{reduced}(\delta(\alpha-1)\gle (a^*)^{q_a^*})\in \mi{clo}$.
We get two cases for $(a^*)^{q_a^*}\gleq \delta(\alpha-1)$ and $\delta(\alpha-1)\gle (a^*)^{q_a^*}$.

Case 2.10.1.2.2.1.2.2.1:
$(a^*)^{q_a^*}\gleq \delta(\alpha-1)\in \mi{clo}$.
Then $\mi{atoms}((a^*)^{q_a^*})\cup \mi{qatoms}((a^*)^{q_a^*})\subseteq \mi{dom}({\mc V}_{\alpha-1})$,
$\|(a^*)^{q_a^*}\|^{{\mc V}_{\alpha-1}}={\mc V}_{\alpha-1}(a^*)^{q_a^*}\in \mbb{DE}_{\alpha-1}$,
${\mc V}_{\alpha-1}(a^*)^{q_a^*}\leq \bigfvee \mbb{DE}_{\alpha-1}={\mc V}_{\alpha-1}(a^*)^{w_a^*}$,
${\mc V}_{\alpha-1}(a^*)\in (0,1)$,
$w_a^*\leq q_a^*$, which is a contradiction with $q_a^*<w_a^*$.

Case 2.10.1.2.2.1.2.2.2:
$\delta(\alpha-1)\gle (a^*)^{q_a^*}\in \mi{clo}$.
The same as Case 2.10.1.2.2.1.2.1.2.

Case 2.10.1.2.2.2:
$\|\varepsilon_1\|^{{\mc V}_{\alpha-1}}=\|\upsilon_2\|^{{\mc V}_{\alpha-1}}$.
Then $\mi{atoms}(\varepsilon_1)\cup \mi{qatoms}(\varepsilon_1), \mi{atoms}(\upsilon_2)\cup \mi{qatoms}(\upsilon_2)\subseteq \mi{dom}({\mc V}_{\alpha-1})$,
$\|\varepsilon_1\|^{{\mc V}_{\alpha-1}}=\|\upsilon_2\|^{{\mc V}_{\alpha-1}}\in (0,1]$,
$\frac{\|\varepsilon_1\|^{{\mc V}_{\alpha-1}}}
      {\|\upsilon_2\|^{{\mc V}_{\alpha-1}}}=1$,
$\mbb{E}_{\alpha-1}=\emptyset$.
We get two cases for $\bigfvee \mbb{DE}_{\alpha-1}\underset{\text{(\ref{eq8j}b)}}{\in} [0,1]$ and $\frac{\|\varepsilon_1\|^{{\mc V}_{\alpha-1}}}
                                                                                                        {\|\upsilon_2\|^{{\mc V}_{\alpha-1}}}=1$.

Case 2.10.1.2.2.2.1:
$\bigfvee \mbb{DE}_{\alpha-1}<\frac{\|\varepsilon_1\|^{{\mc V}_{\alpha-1}}}
                                   {\|\upsilon_2\|^{{\mc V}_{\alpha-1}}}=1$.
Then $\bigfvee \mbb{DE}_{\alpha-1}\in [0,1]$,
$\bigfvee \mbb{DE}_{\alpha-1}\in [0,1)$,
$\varepsilon_1\gleq (\upsilon_2\mult \delta(\alpha-1)^r)\in \mi{clo}$,
$\mi{atoms}(\varepsilon_1)\cup \mi{qatoms}(\varepsilon_1), \mi{atoms}(\upsilon_2)\cup \mi{qatoms}(\upsilon_2)\subseteq \mi{dom}({\mc V}_{\alpha-1})$;
either $\upsilon_2=\gu$,
$\varepsilon_1\gleq (\upsilon_2\mult \delta(\alpha-1)^r)=\varepsilon_1\gleq (\gu\mult \delta(\alpha-1)^r)=\varepsilon_1\gleq \delta(\alpha-1)^r\in \mi{clo}$,
$\left(\|\varepsilon_1\|^{{\mc V}_{\alpha-1}}\right)^{\frac{1}{r}}=\left(\|\upsilon_2\|^{{\mc V}_{\alpha-1}}\right)^{\frac{1}{r}}={\mc V}_{\alpha-1}(\gu)^{\frac{1}{r}}=1\in \mbb{DE}_{\alpha-1}$,
$\bigfvee \mbb{DE}_{\alpha-1}=1<\frac{\|\varepsilon_1\|^{{\mc V}_{\alpha-1}}}
                                     {\|\upsilon_2\|^{{\mc V}_{\alpha-1}}}=1$, which is a contradiction;
or $\upsilon_2\in \mi{GConj}_{{\mc A}^\gu}^{{\mc L}\cup \tilde{\mbb{W}}^*}$;
$\upsilon_2\in \mi{GConj}_{{\mc A}^\gu}^{{\mc L}\cup \tilde{\mbb{W}}^*}$,
$\mi{atoms}(\upsilon_2)\cup \mi{tcons}(\upsilon_2)\cup \mi{qatoms}(\upsilon_2)\subseteq {\mc A}^\gu=\mi{atoms}(\mbb{S})\cup \{\gu\}\cup (\mi{tcons}(\mbb{S})\cap \overline{C}_{\mc L})\cup \mi{qatoms}(\mbb{S})$,
$\mi{tcons}(\upsilon_2)\subseteq \mi{tcons}(\mbb{S})\cap \overline{C}_{\mc L}\subseteq \mi{dom}({\mc V}_{\alpha-1})$, 
$\mi{atoms}(\upsilon_2)\cup \mi{tcons}(\upsilon_2)\cup \mi{qatoms}(\upsilon_2)\subseteq \mi{atoms}(\mbb{S})\cup (\mi{tcons}(\mbb{S})\cap \overline{C}_{\mc L})\cup \mi{qatoms}(\mbb{S})$,
$\upsilon_2=a_0^{q_0}\swedge\cdots\swedge a_n^{q_n}$, 
$a_i\in \mi{atoms}(\upsilon_2)\cup \mi{tcons}(\upsilon_2)\cup \mi{qatoms}(\upsilon_2)\subseteq
        \mi{dom}({\mc V}_{\alpha-1})\cap (\mi{atoms}(\mbb{S})\cup (\mi{tcons}(\mbb{S})\cap \overline{C}_{\mc L})\cup \mi{qatoms}(\mbb{S}))$; 
for all $i<i'\leq n$, $a_i\neq a_{i'}$; 
$q_i\in \mbb{Q}^+$;
for all $i\leq n$,
either $a_i\in \mi{tcons}(\mbb{S})\cap \overline{C}_{\mc L}=\mi{tcons}(S)\cap \overline{C}_{\mc L}$, 
$a_i\gle \gu\in \mi{ordtcons}(S)\subseteq \mbb{S}$,
$a_i\in \mi{GConj}_{{\mc A}^\gu}^{{\mc L}\cup \tilde{\mbb{W}}^*}$,
${\mc A}^\gu=\mi{atoms}(\mbb{S})\cup \{\gu\}\cup (\mi{tcons}(\mbb{S})\cap \overline{C}_{\mc L})\cup \mi{qatoms}(\mbb{S})\subseteq
             \mi{GAtom}_{{\mc L}\cup \tilde{\mbb{W}}^*}\cup \{\gu\}\cup \overline{C}_{\mc L}\cup \mi{GQAtom}_{{\mc L}\cup \tilde{\mbb{W}}^*}$,
$a_i\gle \gu\in \mi{GOrdLit}_{{\mc A}^\gu}^{{\mc L}\cup \tilde{\mbb{W}}^*}\subseteq
                \mi{GOrdLit}_{\mi{GAtom}_{{\mc L}\cup \tilde{\mbb{W}}^*}\cup \{\gu\}\cup \overline{C}_{\mc L}\cup \mi{GQAtom}_{{\mc L}\cup \tilde{\mbb{W}}^*}}^{{\mc L}\cup \tilde{\mbb{W}}^*}$,
$a_i\not\in \{\gz,\gu\}$,
$a_i\not\sqsubseteq \gu$;
$a_i\gle \gu$ is not a contradiction or a tautology;
$\{a_i\gle \gu\}\subseteq \mbb{S}$ is guarded with respect to $\mbb{S}$;
$a_i\gle \gu\in \langle \mbb{S}\rangle$,
$a_i\gle \gu=\mi{reduced}(a_i\gle \gu)\in \mi{clo}$,
$(a_i\gle \gu)^{q_i}=a_i^{q_i}\gle \gu\underset{\text{(\ref{eq8d})}}{\in} \mi{clo}$;
or $a_i\in \mi{atoms}(\mbb{S})\cup \mi{qatoms}(\mbb{S})$,
$a_i\gleq \gu\underset{\text{(\ref{eq8aaaaz})}}{\in} \mbb{S}$,
$a_i\in \mi{GConj}_{{\mc A}^\gu}^{{\mc L}\cup \tilde{\mbb{W}}^*}$,
$a_i\gleq \gu\in \mi{GOrdLit}_{{\mc A}^\gu}^{{\mc L}\cup \tilde{\mbb{W}}^*}\subseteq
                 \mi{GOrdLit}_{\mi{GAtom}_{{\mc L}\cup \tilde{\mbb{W}}^*}\cup \{\gu\}\cup \overline{C}_{\mc L}\cup \mi{GQAtom}_{{\mc L}\cup \tilde{\mbb{W}}^*}}^{{\mc L}\cup \tilde{\mbb{W}}^*}$;
$a_i\gleq \gu$ is not a contradiction; 
$a_i\gleq \gu$ is a tautology of the allowed form; 
$\{a_i\gleq \gu\}\subseteq \mbb{S}$ is guarded with respect to $\mbb{S}$;
$a_i\gleq \gu\in \langle \mbb{S}\rangle$,
$a_i\gleq \gu=\mi{reduced}(\delta(\alpha-1)\gleq \gu)\in \mi{clo}$,
$(a_i\gleq \gu)^{q_i}=a_i^{q_i}\gleq \gu\underset{\text{(\ref{eq8d})}}{\in} \mi{clo}$;
$\|\varepsilon_1\|^{{\mc V}_{\alpha-1}}\in (0,1]$;
either $\mi{tcons}(\upsilon_2)=\emptyset$;
for all $i\leq n$, $a_i\in \mi{atoms}(\upsilon_2)\cup \mi{qatoms}(\upsilon_2)\subseteq \mi{atoms}(\mbb{S})\cup \mi{qatoms}(\mbb{S})$ and $a_i^{q_i}\gleq \gu\in \mi{clo}$; 
$\upsilon_2\gleq \gu=a_0^{q_0}\swedge\cdots\swedge a_n^{q_n}\gleq \gu=(\bigmult_{i=0}^n a_i^{q_i})\gleq \gu=
 \mi{reduced}(\bigmult_{i=0}^n (a_i^{q_i}\gleq \gu))=\mi{reduced}((\bigmult_{i=0}^n a_i^{q_i})\gleq \gu)\overset{\text{(\ref{eq7k})}}{\underset{\text{(\ref{eq8c})}}{\in}} \mi{clo}$,
$\delta(\alpha-1)\in \mi{atoms}(\mbb{S})\cup \mi{qatoms}(\mbb{S})$,
$\delta(\alpha-1)\not\in \mi{dom}({\mc V}_{\alpha-1})\supseteq \mi{atoms}(\varepsilon_1)\cup \mi{qatoms}(\varepsilon_1)$,
\begin{alignat*}{1}
& \mi{reduced}((\varepsilon_1\gleq (\upsilon_2\mult \delta(\alpha-1)^r))\mult (\upsilon_2\gleq \gu))= \\
& \mi{reduced}((\varepsilon_1\mult \upsilon_2)\gleq (\delta(\alpha-1)^r\mult \upsilon_2))\overset{\text{(\ref{eq7h})}}{=\!\!=} \\
& \mi{reduced}(\varepsilon_1\gleq \delta(\alpha-1)^r)=\varepsilon_1\gleq \delta(\alpha-1)^r\underset{\text{(\ref{eq8c})}}{\in} \mi{clo},
\end{alignat*}
$\left(\|\varepsilon_1\|^{{\mc V}_{\alpha-1}}\right)^{\frac{1}{r}}\in \mbb{DE}_{\alpha-1}$,
$\left(\|\varepsilon_1\|^{{\mc V}_{\alpha-1}}\right)^{\frac{1}{r}}\leq \bigfvee \mbb{DE}_{\alpha-1}<\frac{\|\varepsilon_1\|^{{\mc V}_{\alpha-1}}}
                                                                                                         {\|\upsilon_2\|^{{\mc V}_{\alpha-1}}}={\mc V}_{\alpha-1}(\gu)=1$, 
$\|\varepsilon_1\|^{{\mc V}_{\alpha-1}}=\left(\|\varepsilon_1\|^{{\mc V}_{\alpha-1}}\right)^{\frac{r}{r}}\in (0,1)$,
$\varepsilon_1\neq \gu$;
or $\mi{tcons}(\upsilon_2)=\mi{tcons}(a_0^{q_0}\swedge\cdots\swedge a_n^{q_n})\neq \emptyset$;
there exists $i^*\leq n$ satisfying $a_{i^*}\in \mi{tcons}(\upsilon_2)\subseteq \mi{tcons}(\mbb{S})\cap \overline{C}_{\mc L}$ and $a_{i^*}^{q_{i^*}}\gle \gu\in \mi{clo}$; 
$\upsilon_2\gle \gu=a_0^{q_0}\swedge\cdots\swedge a_n^{q_n}\gle \gu=(\bigmult_{i=0}^n a_i^{q_i})\gle \gu=
 \mi{reduced}(\bigmult_{i=0}^n (a_i^{q_i}\diamond_i \gu))=\mi{reduced}((\bigmult_{i=0}^n a_i^{q_i})\gle \gu)\overset{\text{(\ref{eq7k})}}{\underset{\text{(\ref{eq8c})}}{\in}} \mi{clo}$,
$\diamond_i\in \{\gleq,\gle\}$,
$(\mi{atoms}(\varepsilon_1)\cup (\mi{tcons}(\varepsilon_1)\cap \overline{C}_{\mc L})\cup \mi{qatoms}(\varepsilon_1))\cap
 (\mi{atoms}(\upsilon_2)\cup (\mi{tcons}(\upsilon_2)\cap \overline{C}_{\mc L})\cup \mi{qatoms}(\upsilon_2))=\emptyset$,
$\varepsilon_1\gleq \upsilon_2\in \mi{clo}$,
\begin{alignat*}{1}
& \mi{reduced}((\varepsilon_1\gleq \upsilon_2)\mult (\upsilon_2\gle \gu))= \\
& \mi{reduced}((\varepsilon_1\mult \upsilon_2)\gle \upsilon_2)\overset{\text{(\ref{eq7h})}}{=\!\!=} \\
& \mi{reduced}(\varepsilon_1\gle \gu)=\varepsilon_1\gle \gu\underset{\text{(\ref{eq8c})}}{\in} \mi{clo};
\end{alignat*}
by the induction hypothesis for $\alpha-1$, $\|\varepsilon_1\|^{{\mc V}_{\alpha-1}}\underset{\text{(e)}}{<} {\mc V}_{\alpha-1}(\gu)=1$;
$\|\varepsilon_1\|^{{\mc V}_{\alpha-1}}\in (0,1)$,
$\varepsilon_1\neq \gu$;
$\|\varepsilon_1\|^{{\mc V}_{\alpha-1}}=\|\upsilon_2\|^{{\mc V}_{\alpha-1}}\in (0,1)$,
$\varepsilon_1\neq \gu$,
$\varepsilon_1\in \mi{GConj}_{{\mc A}^\gu}^{{\mc L}\cup \tilde{\mbb{W}}^*}$,
$\mi{atoms}(\varepsilon_1)\cup \mi{tcons}(\varepsilon_1)\cup \mi{qatoms}(\varepsilon_1)\subseteq {\mc A}^\gu=\mi{atoms}(\mbb{S})\cup \{\gu\}\cup (\mi{tcons}(\mbb{S})\cap \overline{C}_{\mc L})\cup \mi{qatoms}(\mbb{S})$,
$\mi{tcons}(\varepsilon_1)\subseteq \mi{tcons}(\mbb{S})\cap \overline{C}_{\mc L}\subseteq \mi{dom}({\mc V}_{\alpha-1})$, 
$\mi{atoms}(\varepsilon_1)\cup \mi{tcons}(\varepsilon_1)\cup \mi{qatoms}(\varepsilon_1)\subseteq \mi{atoms}(\mbb{S})\cup (\mi{tcons}(\mbb{S})\cap \overline{C}_{\mc L})\cup \mi{qatoms}(\mbb{S})$;
there exists $a^*\in \mi{atoms}(\varepsilon_1)\cup \mi{tcons}(\varepsilon_1)\cup \mi{qatoms}(\varepsilon_1)\subseteq 
                     \mi{dom}({\mc V}_{\alpha-1})\cap (\mi{atoms}(\mbb{S})\cup (\mi{tcons}(\mbb{S})\cap \overline{C}_{\mc L})\cup \mi{qatoms}(\mbb{S}))$ satisfying ${\mc V}_{\alpha-1}(a^*)\in (0,1)$.
We get two cases for $\bigfvee \mbb{DE}_{\alpha-1}\in [0,1)$.

Case 2.10.1.2.2.2.1.1:
$\bigfvee \mbb{DE}_{\alpha-1}=0$.
Let $q_a^*\in \mbb{Q}^+$.
Then $a^*\in \mi{atoms}(\varepsilon_1)\cup \mi{tcons}(\varepsilon_1)\cup \mi{qatoms}(\varepsilon_1)\subseteq 
             \mi{dom}({\mc V}_{\alpha-1})\cap (\mi{atoms}(\mbb{S})\cup (\mi{tcons}(\mbb{S})\cap \overline{C}_{\mc L})\cup \mi{qatoms}(\mbb{S}))$,
${\mc V}_{\alpha-1}(a^*)\in (0,1)$,
$\mi{atoms}(\upsilon_2)\cup \mi{qatoms}(\upsilon_2)\subseteq \mi{dom}({\mc V}_{\alpha-1})$,
$\|\upsilon_2\|^{{\mc V}_{\alpha-1}}\in (0,1)$,
\begin{equation*}
\left(\frac{\|\varepsilon_1\|^{{\mc V}_{\alpha-1}}}
           {\|\upsilon_2\|^{{\mc V}_{\alpha-1}}}\right)^{\frac{1}{r}}={\mc V}_{\alpha-1}(a^*)^0=1,
\end{equation*}
$(a^*)^{q_a^*}\in \mi{GConj}_{{\mc A}^\gu}^{{\mc L}\cup \tilde{\mbb{W}}^*}$,
$\mi{atoms}((a^*)^{q_a^*})\cup \mi{qatoms}((a^*)^{q_a^*})=\mi{atoms}(a^*)\cup \mi{qatoms}(a^*)\subseteq \{a^*\}\subseteq \mi{dom}({\mc V}_{\alpha-1})$,
$\delta(\alpha-1)\in \mi{atoms}(\mbb{S})\cup \mi{qatoms}(\mbb{S})$,
$\delta(\alpha-1)\in \mi{GConj}_{{\mc A}^\gu}^{{\mc L}\cup \tilde{\mbb{W}}^*}$,
$\delta(\alpha-1)\not\in \mi{dom}({\mc V}_{\alpha-1})\supseteq \mi{atoms}(a^*)\cup \mi{qatoms}(a^*)$,
$\delta(\alpha-1)\neq a^*$,
$(\mi{atoms}(\delta(\alpha-1))\cup \mi{tcons}(\delta(\alpha-1))\cup \mi{qatoms}(\delta(\alpha-1)))\cap (\mi{atoms}((a^*)^{q_a^*})\cup \mi{tcons}((a^*)^{q_a^*})\cup \mi{qatoms}((a^*)^{q_a^*}))=
 \{\delta(\alpha-1)\}\cap \{a^*\}=\emptyset$,
$\delta(\alpha-1)\not\in \mi{tcons}(S)\cap \overline{C}_{\mc L}$,
$\delta(\alpha-1)\not\in \mi{GConj}_{\mi{tcons}(S)\cap \overline{C}_{\mc L}}^{\mc L}$;
by (\ref{eq8l}b) for $(a^*)^{q_a^*}$ and $\delta(\alpha-1)$, either $(a^*)^{q_a^*}\gleq \delta(\alpha-1)\in \mbb{S}$ or $\delta(\alpha-1)\gle (a^*)^{q_a^*}\in \mbb{S}$;
${\mc A}^\gu=\mi{atoms}(\mbb{S})\cup \{\gu\}\cup (\mi{tcons}(\mbb{S})\cap \overline{C}_{\mc L})\cup \mi{qatoms}(\mbb{S})\subseteq
             \mi{GAtom}_{{\mc L}\cup \tilde{\mbb{W}}^*}\cup \{\gu\}\cup \overline{C}_{\mc L}\cup \mi{GQAtom}_{{\mc L}\cup \tilde{\mbb{W}}^*}$,
$(a^*)^{q_a^*}\gleq \delta(\alpha-1), \delta(\alpha-1)\gle (a^*)^{q_a^*}\in \mi{GOrdLit}_{{\mc A}^\gu}^{{\mc L}\cup \tilde{\mbb{W}}^*}\subseteq
                                                                            \mi{GOrdLit}_{\mi{GAtom}_{{\mc L}\cup \tilde{\mbb{W}}^*}\cup \{\gu\}\cup \overline{C}_{\mc L}\cup \mi{GQAtom}_{{\mc L}\cup \tilde{\mbb{W}}^*}}^{{\mc L}\cup \tilde{\mbb{W}}^*}$,
$\delta(\alpha-1), (a^*)^{q_a^*}\not\in \{\gz,\gu\}$,
$\delta(\alpha-1)\not\sqsubseteq (a^*)^{q_a^*}$;
$(a^*)^{q_a^*}\gleq \delta(\alpha-1)$ and $\delta(\alpha-1)\gle (a^*)^{q_a^*}$ are not contradictions and tautologies;
$\gz\gle \delta(\alpha-1)\in \mbb{S}$,
$\{\gz\gle a \,|\, a\in \mi{atoms}(\varepsilon_1)\cup \mi{qatoms}(\varepsilon_1)\}\subseteq \mbb{S}$;
if $a^*\in \mi{atoms}(\varepsilon_1)\cup \mi{qatoms}(\varepsilon_1)$, $\gz\gle a^*\in \mbb{S}$;
either $\{(a^*)^{q_a^*}\gleq \delta(\alpha-1)\}\subseteq \mbb{S}$ is guarded with respect to $\mbb{S}$,
or $\{\delta(\alpha-1)\gle (a^*)^{q_a^*}\}\subseteq \mbb{S}$ is guarded with respect to $\mbb{S}$;
either $(a^*)^{q_a^*}\gleq \delta(\alpha-1)\in \langle \mbb{S}\rangle$ or $\delta(\alpha-1)\gle (a^*)^{q_a^*}\in \langle \mbb{S}\rangle$,
either $(a^*)^{q_a^*}\gleq \delta(\alpha-1)=\mi{reduced}((a^*)^{q_a^*}\gleq \delta(\alpha-1))\in \mi{clo}$
or $\delta(\alpha-1)\gle (a^*)^{q_a^*}=\mi{reduced}(\delta(\alpha-1)\gle (a^*)^{q_a^*})\in \mi{clo}$.
We get two cases for $(a^*)^{q_a^*}\gleq \delta(\alpha-1)$ and $\delta(\alpha-1)\gle (a^*)^{q_a^*}$.

Case 2.10.1.2.2.2.1.1.1:
$(a^*)^{q_a^*}\gleq \delta(\alpha-1)\in \mi{clo}$.
This case is the same as Case 2.10.1.2.2.1.2.1.1.

Case 2.10.1.2.2.2.1.1.2:
$\delta(\alpha-1)\gle (a^*)^{q_a^*}\in \mi{clo}$.
Then $\varepsilon_1^{\frac{1}{r}}\gleq (\upsilon_2^{\frac{1}{r}}\mult \delta(\alpha-1))\in \mi{clo}$,
\begin{alignat*}{1}
& \mi{reduced}((\varepsilon_1^{\frac{1}{r}}\gleq (\upsilon_2^{\frac{1}{r}}\mult \delta(\alpha-1)))\mult (\delta(\alpha-1)\gle (a^*)^{q_a^*}))= \\
& \mi{reduced}((\varepsilon_1^{\frac{1}{r}}\mult \delta(\alpha-1))\gle (\upsilon_2^{\frac{1}{r}}\mult (a^*)^{q_a^*}\mult \delta(\alpha-1)))\overset{\text{(\ref{eq7h})}}{=\!\!=} \\
& \mi{reduced}(\varepsilon_1^{\frac{1}{r}}\gle (\upsilon_2^{\frac{1}{r}}\mult (a^*)^{q_a^*}))= \\
& \mi{reduced}^-(\varepsilon_1^{\frac{1}{r}}\gle (\upsilon_2^{\frac{1}{r}}\mult (a^*)^{q_a^*}))\gle
  \mi{reduced}^+(\varepsilon_1^{\frac{1}{r}}\gle (\upsilon_2^{\frac{1}{r}}\mult (a^*)^{q_a^*}))\underset{\text{(\ref{eq8c})}}{\in} \mi{clo},
\end{alignat*}
$\mi{atoms}(\upsilon_2)\cup \mi{qatoms}(\upsilon_2), \mi{atoms}(a^*)\cup \mi{qatoms}(a^*)\subseteq \mi{dom}({\mc V}_{\alpha-1})$,
$\mi{atoms}(\mi{reduced}^-(\varepsilon_1^{\frac{1}{r}}\gle (\upsilon_2^{\frac{1}{r}}\mult (a^*)^{q_a^*})))\cup\linebreak[4]
 \mi{qatoms}(\mi{reduced}^-(\varepsilon_1^{\frac{1}{r}}\gle (\upsilon_2^{\frac{1}{r}}\mult (a^*)^{q_a^*})))\underset{\text{(\ref{eq7a})}}{\subseteq}
 \mi{atoms}(\varepsilon_1^{\frac{1}{r}})\cup \mi{qatoms}(\varepsilon_1^{\frac{1}{r}})=\mi{atoms}(\varepsilon_1)\cup \mi{qatoms}(\varepsilon_1)\subseteq \mi{dom}({\mc V}_{\alpha-1})$,
$\mi{atoms}(\mi{reduced}^+(\varepsilon_1^{\frac{1}{r}}\gle (\upsilon_2^{\frac{1}{r}}\mult (a^*)^{q_a^*})))\cup
 \mi{qatoms}(\mi{reduced}^+(\varepsilon_1^{\frac{1}{r}}\gle (\upsilon_2^{\frac{1}{r}}\mult (a^*)^{q_a^*})))\underset{\text{(\ref{eq7b})}}{\subseteq}
 \mi{atoms}(\upsilon_2^{\frac{1}{r}}\mult (a^*)^{q_a^*})\cup \mi{qatoms}(\upsilon_2^{\frac{1}{r}}\mult (a^*)^{q_a^*})=
 \mi{atoms}(\upsilon_2)\cup \mi{qatoms}(\upsilon_2)\cup \mi{atoms}(a^*)\cup \mi{qatoms}(a^*)\subseteq \mi{dom}({\mc V}_{\alpha-1})$;
by the induction hypothesis for $\alpha-1$, 
$\|\mi{reduced}^-(\varepsilon_1^{\frac{1}{r}}\gle (\upsilon_2^{\frac{1}{r}}\mult (a^*)^{q_a^*}))\|^{{\mc V}_{\alpha-1}}\underset{\text{(e)}}{<}
 \|\mi{reduced}^+(\varepsilon_1^{\frac{1}{r}}\gle (\upsilon_2^{\frac{1}{r}}\mult (a^*)^{q_a^*}))\|^{{\mc V}_{\alpha-1}}$;
$\|\varepsilon_1\|^{{\mc V}_{\alpha-1}}, \|\upsilon_2\|^{{\mc V}_{\alpha-1}}\in (0,1)$,
$\|\varepsilon_1^{\frac{1}{r}}\|^{{\mc V}_{\alpha-1}}=\left(\|\varepsilon_1\|^{{\mc V}_{\alpha-1}}\right)^{\frac{1}{r}}\in (0,1)$,
$\|\upsilon_2^{\frac{1}{r}}\|^{{\mc V}_{\alpha-1}}=\left(\|\upsilon_2\|^{{\mc V}_{\alpha-1}}\right)^{\frac{1}{r}}\in (0,1)$,
$\|\varepsilon_1^{\frac{1}{r}}\|^{{\mc V}_{\alpha-1}}=\left(\|\varepsilon_1\|^{{\mc V}_{\alpha-1}}\right)^{\frac{1}{r}}\underset{\text{(\ref{eq7iiii})}}{<}
 \|\upsilon_2^{\frac{1}{r}}\mult (a^*)^{q_a^*}\|^{{\mc V}_{\alpha-1}}=\left(\|\upsilon_2\|^{{\mc V}_{\alpha-1}}\right)^{\frac{1}{r}}\fswedge {\mc V}_{\alpha-1}(a^*)^{q_a^*}$,
$\frac{\left(\|\varepsilon_1\|^{{\mc V}_{\alpha-1}}\right)^{\frac{1}{r}}}
      {\left(\|\upsilon_2\|^{{\mc V}_{\alpha-1}}\right)^{\frac{1}{r}}}=\left(\frac{\|\varepsilon_1\|^{{\mc V}_{\alpha-1}}}
                                                                                  {\|\upsilon_2\|^{{\mc V}_{\alpha-1}}}\right)^{\frac{1}{r}}={\mc V}_{\alpha-1}(a^*)^0<
 {\mc V}_{\alpha-1}(a^*)^{q_a^*}$,
${\mc V}_{\alpha-1}(a^*)\in (0,1)$,
$q_a^*<0$, which is a contradiction with $q_a^*\in \mbb{Q}^+$.

Case 2.10.1.2.2.2.1.2:
$\bigfvee \mbb{DE}_{\alpha-1}\in (0,1)$.
Then $a^*\in \mi{atoms}(\varepsilon_1)\cup \mi{tcons}(\varepsilon_1)\cup \mi{qatoms}(\varepsilon_1)\subseteq 
             \mi{dom}({\mc V}_{\alpha-1})\cap (\mi{atoms}(\mbb{S})\cup (\mi{tcons}(\mbb{S})\cap \overline{C}_{\mc L})\cup \mi{qatoms}(\mbb{S}))$,
${\mc V}_{\alpha-1}(a^*)\in (0,1)$;
there exists $w_a^*\in \mbb{R}^+$ satisfying $\bigfvee \mbb{DE}_{\alpha-1}={\mc V}_{\alpha-1}(a^*)^{w_a^*}\in (0,1)$;
$\mi{atoms}(\upsilon_2)\cup \mi{qatoms}(\upsilon_2)\subseteq \mi{dom}({\mc V}_{\alpha-1})$,
$\|\upsilon_2\|^{{\mc V}_{\alpha-1}}\in (0,1)$,
\begin{equation*}
\bigfvee \mbb{DE}_{\alpha-1}={\mc V}_{\alpha-1}(a^*)^{w_a^*}<\left(\frac{\|\varepsilon_1\|^{{\mc V}_{\alpha-1}}}
                                                                        {\|\upsilon_2\|^{{\mc V}_{\alpha-1}}}\right)^{\frac{1}{r}}={\mc V}_{\alpha-1}(a^*)^0=1;
\end{equation*}
there exists $q_a^*\in \mbb{Q}^+$ satisfying $q_a^*<w_a^*$;
$(a^*)^{q_a^*}\in \mi{GConj}_{{\mc A}^\gu}^{{\mc L}\cup \tilde{\mbb{W}}^*}$,
$\mi{atoms}((a^*)^{q_a^*})\cup \mi{qatoms}((a^*)^{q_a^*})=\mi{atoms}(a^*)\cup \mi{qatoms}(a^*)\subseteq \{a^*\}\subseteq \mi{dom}({\mc V}_{\alpha-1})$,
$\delta(\alpha-1)\in \mi{atoms}(\mbb{S})\cup \mi{qatoms}(\mbb{S})$,
$\delta(\alpha-1)\in \mi{GConj}_{{\mc A}^\gu}^{{\mc L}\cup \tilde{\mbb{W}}^*}$,
$\delta(\alpha-1)\not\in \mi{dom}({\mc V}_{\alpha-1})\supseteq \mi{atoms}(a^*)\cup \mi{qatoms}(a^*)$,
$\delta(\alpha-1)\neq a^*$,
$(\mi{atoms}(\delta(\alpha-1))\cup \mi{tcons}(\delta(\alpha-1))\cup \mi{qatoms}(\delta(\alpha-1)))\cap (\mi{atoms}((a^*)^{q_a^*})\cup \mi{tcons}((a^*)^{q_a^*})\cup \mi{qatoms}((a^*)^{q_a^*}))=
 \{\delta(\alpha-1)\}\cap \{a^*\}=\emptyset$,
$\delta(\alpha-1)\not\in \mi{tcons}(S)\cap \overline{C}_{\mc L}$,
$\delta(\alpha-1)\not\in \mi{GConj}_{\mi{tcons}(S)\cap \overline{C}_{\mc L}}^{\mc L}$;
by (\ref{eq8l}b) for $(a^*)^{q_a^*}$ and $\delta(\alpha-1)$, either $(a^*)^{q_a^*}\gleq \delta(\alpha-1)\in \mbb{S}$ or $\delta(\alpha-1)\gle (a^*)^{q_a^*}\in \mbb{S}$;
${\mc A}^\gu=\mi{atoms}(\mbb{S})\cup \{\gu\}\cup (\mi{tcons}(\mbb{S})\cap \overline{C}_{\mc L})\cup \mi{qatoms}(\mbb{S})\subseteq
             \mi{GAtom}_{{\mc L}\cup \tilde{\mbb{W}}^*}\cup \{\gu\}\cup \overline{C}_{\mc L}\cup \mi{GQAtom}_{{\mc L}\cup \tilde{\mbb{W}}^*}$,
$(a^*)^{q_a^*}\gleq \delta(\alpha-1), \delta(\alpha-1)\gle (a^*)^{q_a^*}\in \mi{GOrdLit}_{{\mc A}^\gu}^{{\mc L}\cup \tilde{\mbb{W}}^*}\subseteq
                                                                            \mi{GOrdLit}_{\mi{GAtom}_{{\mc L}\cup \tilde{\mbb{W}}^*}\cup \{\gu\}\cup \overline{C}_{\mc L}\cup \mi{GQAtom}_{{\mc L}\cup \tilde{\mbb{W}}^*}}^{{\mc L}\cup \tilde{\mbb{W}}^*}$,
$\delta(\alpha-1), (a^*)^{q_a^*}\not\in \{\gz,\gu\}$,
$\delta(\alpha-1)\not\sqsubseteq (a^*)^{q_a^*}$;
$(a^*)^{q_a^*}\gleq \delta(\alpha-1)$ and $\delta(\alpha-1)\gle (a^*)^{q_a^*}$ are not contradictions and tautologies;
$\gz\gle \delta(\alpha-1)\in \mbb{S}$,
$\{\gz\gle a \,|\, a\in \mi{atoms}(\varepsilon_1)\cup \mi{qatoms}(\varepsilon_1)\}\subseteq \mbb{S}$;
if $a^*\in \mi{atoms}(\varepsilon_1)\cup \mi{qatoms}(\varepsilon_1)$, $\gz\gle a^*\in \mbb{S}$;
either $\{(a^*)^{q_a^*}\gleq \delta(\alpha-1)\}\subseteq \mbb{S}$ is guarded with respect to $\mbb{S}$,
or $\{\delta(\alpha-1)\gle (a^*)^{q_a^*}\}\subseteq \mbb{S}$ is guarded with respect to $\mbb{S}$;
either $(a^*)^{q_a^*}\gleq \delta(\alpha-1)\in \langle \mbb{S}\rangle$ or $\delta(\alpha-1)\gle (a^*)^{q_a^*}\in \langle \mbb{S}\rangle$,
either $(a^*)^{q_a^*}\gleq \delta(\alpha-1)=\mi{reduced}((a^*)^{q_a^*}\gleq \delta(\alpha-1))\in \mi{clo}$
or $\delta(\alpha-1)\gle (a^*)^{q_a^*}=\mi{reduced}(\delta(\alpha-1)\gle (a^*)^{q_a^*})\in \mi{clo}$.
We get two cases for $(a^*)^{q_a^*}\gleq \delta(\alpha-1)$ and $\delta(\alpha-1)\gle (a^*)^{q_a^*}$.

Case 2.10.1.2.2.2.1.2.1:
$(a^*)^{q_a^*}\gleq \delta(\alpha-1)\in \mi{clo}$.
This case is the same as Case 2.10.1.2.2.1.2.2.1.

Case 2.10.1.2.2.2.1.2.2:
$\delta(\alpha-1)\gle (a^*)^{q_a^*}\in \mi{clo}$.
This case is the same as Case 2.10.1.2.2.2.1.1.2.

Case 2.10.1.2.2.2.2:
$\bigfvee \mbb{DE}_{\alpha-1}=\frac{\|\varepsilon_1\|^{{\mc V}_{\alpha-1}}}
                                   {\|\upsilon_2\|^{{\mc V}_{\alpha-1}}}=1$.
Then $\mbb{E}_{\alpha-1}=\emptyset$,
$\mi{atoms}(\varepsilon_1)\cup \mi{qatoms}(\varepsilon_1), \mi{atoms}(\upsilon_2)\cup \mi{qatoms}(\upsilon_2)\subseteq \mi{dom}({\mc V}_{\alpha-1})\subseteq \mi{dom}({\mc V}_\alpha)$,
$\mi{atoms}(\varepsilon_2)\cup \mi{qatoms}(\varepsilon_2)\subseteq \mi{dom}({\mc V}_\alpha)$,
$\|\upsilon_2\|^{{\mc V}_{\alpha-1}}\in (0,1]$,
\begin{alignat*}{1}
& \frac{\|\varepsilon_1\|^{{\mc V}_{\alpha-1}}}
       {\|\upsilon_2\|^{{\mc V}_{\alpha-1}}}=\bigfvee \mbb{DE}_{\alpha-1}=1\underset{\text{(\ref{eq8j}b)}}{\leq} {\mc V}_\alpha(\delta(\alpha-1))=\sigma_{\alpha-1}=1, \\[1mm]
& \|\varepsilon_1\|^{{\mc V}_\alpha}\overset{\text{(b)}}{=\!\!=} \|\varepsilon_1\|^{{\mc V}_{\alpha-1}}=\|\upsilon_2\|^{{\mc V}_{\alpha-1}}= \\
& \|\varepsilon_2\|^{{\mc V}_\alpha}=\|\upsilon_2\mult \delta(\alpha-1)^r\|^{{\mc V}_\alpha}=
  \|\upsilon_2\|^{{\mc V}_\alpha}\fswedge {\mc V}_\alpha(\delta(\alpha-1))^r\overset{\text{(b)}}{=\!\!=}
  \|\upsilon_2\|^{{\mc V}_{\alpha-1}}\fswedge {\mc V}_\alpha(\delta(\alpha-1))^r;
\end{alignat*}
(d) holds.

Case 2.10.1.2.3:
$\diamond=\gle$.
Then $\varepsilon_1\diamond \varepsilon_2=\varepsilon_1\gle \varepsilon_2=\varepsilon_1\gle (\upsilon_2\mult \delta(\alpha-1)^r)\in \mi{clo}$,
$\mi{atoms}(\varepsilon_1)\cup \mi{qatoms}(\varepsilon_1), \mi{atoms}(\upsilon_2)\cup \mi{qatoms}(\upsilon_2)\subseteq \mi{dom}({\mc V}_{\alpha-1})$,
$\varepsilon_1\in \{\gu\}\cup \mi{GConj}_{{\mc A}^\gu}^{{\mc L}\cup \tilde{\mbb{W}}^*}$,
$\mi{atoms}(\varepsilon_1)\cup \mi{tcons}(\varepsilon_1)\cup \mi{qatoms}(\varepsilon_1)\subseteq {\mc A}^\gu=\mi{atoms}(\mbb{S})\cup \{\gu\}\cup (\mi{tcons}(\mbb{S})\cap \overline{C}_{\mc L})\cup \mi{qatoms}(\mbb{S})$;
there exist $\{l_0,\dots,l_n\}\subseteq \mbb{S}$ being guarded with respect to $\mbb{S}$,
$\langle l_0\rangle,\dots,\langle l_n\rangle\in \langle \mbb{S}\rangle$, $r_0,\dots,r_n\in \mbb{Q}^+$ satisfying 
$\varepsilon_1\gle (\upsilon_2\mult \delta(\alpha-1)^r)=\mi{reduced}(\bigmult_{i=0}^n \langle l_i\rangle^{r_i})\in \mi{clo}$;
$\delta(\alpha-1)\in \mi{atoms}(\mbb{S})\cup \mi{qatoms}(\mbb{S})$,
$\mi{atoms}(\varepsilon_1)\cup \mi{qatoms}(\varepsilon_1)\cup \mi{atoms}(\upsilon_2)\cup \mi{qatoms}(\upsilon_2)\cup \mi{atoms}(\delta(\alpha-1))\cup \mi{qatoms}(\delta(\alpha-1))\subseteq 
 \mi{atoms}(\mi{reduced}(\bigmult_{i=0}^n \langle l_i\rangle^{r_i}))\cup \mi{qatoms}(\mi{reduced}(\bigmult_{i=0}^n \langle l_i\rangle^{r_i}))\underset{\text{(\ref{eq7g})}}{\subseteq}
 \mi{atoms}(\bigmult_{i=0}^n \langle l_i\rangle^{r_i})\cup \mi{qatoms}(\bigmult_{i=0}^n \langle l_i\rangle^{r_i})=
 \mi{atoms}(l_0,\dots,l_n)\cup \mi{qatoms}(l_0,\dots,l_n)$,
$\{\gz\gle a \,|\, a\in \mi{atoms}(\varepsilon_1)\cup \mi{qatoms}(\varepsilon_1)\cup \mi{atoms}(\upsilon_2)\cup \mi{qatoms}(\upsilon_2)\cup \mi{atoms}(\delta(\alpha-1))\cup \mi{qatoms}(\delta(\alpha-1))\}\subseteq 
 \{\gz\gle a \,|\, a\in \mi{atoms}(l_0,\dots,l_n)\cup \mi{qatoms}(l_0,\dots,l_n)\}\subseteq \mbb{S}$,
$\gz\gle \delta(\alpha-1)\in \mbb{S}$;
for all $c\in \mi{tcons}(\varepsilon_1)\subseteq \{\gu\}\cup (\mi{tcons}(\mbb{S})\cap \overline{C}_{\mc L})\subseteq \mi{dom}({\mc V}_{\alpha-1})$,
either $c=\gu$, ${\mc V}_{\alpha-1}(c)={\mc V}_{\alpha-1}(\gu)=1$,
or $c\in \mi{tcons}(\mbb{S})\cap \overline{C}_{\mc L}$, ${\mc V}_{\alpha-1}(c)=\underline{c}\in C_{\mc L}\subseteq (0,1)$;
${\mc V}_{\alpha-1}(c)\in (0,1]$;
for all $a\in \mi{atoms}(\varepsilon_1)\cup \mi{qatoms}(\varepsilon_1)\subseteq \mi{dom}({\mc V}_{\alpha-1})$,
$\gz\gle a\in \mbb{S}$, 
$\gz\gle a\in \langle \mbb{S}\rangle$,
$\mi{dom}({\mc V}_{\alpha-1})=\mi{tcons}(\mbb{S})\cup \delta[\alpha-1]$,
$a\in \delta[\alpha-1]$;
by the induction hypothesis for $\alpha-1$, ${\mc V}_{\alpha-1}(a)\underset{\text{(g)}}{\in} (0,1]$;
$\|\varepsilon_1\|^{{\mc V}_{\alpha-1}}\in (0,1]$;
$\delta(\alpha-1)\in \mi{GConj}_{{\mc A}^\gu}^{{\mc L}\cup \tilde{\mbb{W}}^*}$,
$\delta(\alpha-1)\gleq \gu\underset{\text{(\ref{eq8aaaaz})}}{\in} \mbb{S}$,
${\mc A}^\gu=\mi{atoms}(\mbb{S})\cup \{\gu\}\cup (\mi{tcons}(\mbb{S})\cap \overline{C}_{\mc L})\cup \mi{qatoms}(\mbb{S})\subseteq
             \mi{GAtom}_{{\mc L}\cup \tilde{\mbb{W}}^*}\cup \{\gu\}\cup \overline{C}_{\mc L}\cup \mi{GQAtom}_{{\mc L}\cup \tilde{\mbb{W}}^*}$,
$\delta(\alpha-1)\gleq \gu\in \mi{GOrdLit}_{{\mc A}^\gu}^{{\mc L}\cup \tilde{\mbb{W}}^*}\subseteq
                              \mi{GOrdLit}_{\mi{GAtom}_{{\mc L}\cup \tilde{\mbb{W}}^*}\cup \{\gu\}\cup \overline{C}_{\mc L}\cup \mi{GQAtom}_{{\mc L}\cup \tilde{\mbb{W}}^*}}^{{\mc L}\cup \tilde{\mbb{W}}^*}$;
$\delta(\alpha-1)\gleq \gu$ is not a contradiction; 
$\delta(\alpha-1)\gleq \gu$ is a tautology of the allowed form; 
$\{\delta(\alpha-1)\gleq \gu\}\subseteq \mbb{S}$ is guarded with respect to $\mbb{S}$;
$\delta(\alpha-1)\gleq \gu\in \langle \mbb{S}\rangle$,
$\delta(\alpha-1)\gleq \gu=\mi{reduced}(\delta(\alpha-1)\gleq \gu)\in \mi{clo}$, 
$(\delta(\alpha-1)\gleq \gu)^r=\delta(\alpha-1)^r\gleq \gu\underset{\text{(\ref{eq8d})}}{\in} \mi{clo}$,
$\delta(\alpha-1)^r\in \mi{GConj}_{{\mc A}^\gu}^{{\mc L}\cup \tilde{\mbb{W}}^*}$,
$(\mi{atoms}(\varepsilon_1)\cup (\mi{tcons}(\varepsilon_1)\cap \overline{C}_{\mc L})\cup \mi{qatoms}(\varepsilon_1))\cap 
 (\mi{atoms}(\upsilon_2)\cup (\mi{tcons}(\upsilon_2)\cap \overline{C}_{\mc L})\cup \mi{qatoms}(\upsilon_2))=
 (\mi{atoms}(\varepsilon_1)\cup (\mi{tcons}(\varepsilon_1)\cap \overline{C}_{\mc L})\cup \mi{qatoms}(\varepsilon_1))\cap
 (\mi{atoms}(\upsilon_2\mult \delta(\alpha-1)^r)\cup (\mi{tcons}(\upsilon_2\mult \delta(\alpha-1)^r)\cap \overline{C}_{\mc L})\cup 
  \mi{qatoms}(\upsilon_2\mult \delta(\alpha-1)^r))=
 (\mi{atoms}(\varepsilon_1)\cup (\mi{tcons}(\varepsilon_1)\cap \overline{C}_{\mc L})\cup \mi{qatoms}(\varepsilon_1))\cap
 (\mi{atoms}(\upsilon_2)\cup \mi{atoms}(\delta(\alpha-1)^r)\cup ((\mi{tcons}(\upsilon_2)\cup \mi{tcons}(\delta(\alpha-1)^r))\cap \overline{C}_{\mc L})\cup \mi{qatoms}(\upsilon_2)\cup \mi{qatoms}(\delta(\alpha-1)^r))\overset{\text{(\ref{eq8aaa})}}{=\!\!=} \emptyset$,
\begin{alignat*}{1}
& \mi{reduced}((\varepsilon_1\gle (\upsilon_2\mult \delta(\alpha-1)^r))\mult (\delta(\alpha-1)^r\gleq \gu))= \\
& \mi{reduced}((\varepsilon_1\mult \delta(\alpha-1)^r)\gle (\upsilon_2\mult \delta(\alpha-1)^r))\overset{\text{(\ref{eq7h})}}{=\!\!=} \\
& \mi{reduced}(\varepsilon_1\gle \upsilon_2)\overset{\text{(\ref{eq7ggg})}}{=\!\!=} \varepsilon_1\gle \upsilon_2\underset{\text{(\ref{eq8c})}}{\in} \mi{clo};
\end{alignat*}
by the induction hypothesis for $\alpha-1$, $\|\varepsilon_1\|^{{\mc V}_{\alpha-1}}\underset{\text{(e)}}{<} \|\upsilon_2\|^{{\mc V}_{\alpha-1}}\leq {\mc V}_{\alpha-1}(\gu)=1$;
$\varepsilon_1\neq \gu$,
$\varepsilon_1\in \mi{GConj}_{{\mc A}^\gu}^{{\mc L}\cup \tilde{\mbb{W}}^*}$,
$\mi{tcons}(\varepsilon_1)\subseteq \mi{tcons}(\mbb{S})\cap \overline{C}_{\mc L}\subseteq \mi{dom}({\mc V}_{\alpha-1})$, 
$\mi{atoms}(\varepsilon_1)\cup \mi{tcons}(\varepsilon_1)\cup \mi{qatoms}(\varepsilon_1)\subseteq \mi{atoms}(\mbb{S})\cup (\mi{tcons}(\mbb{S})\cap \overline{C}_{\mc L})\cup \mi{qatoms}(\mbb{S})$,
$\|\upsilon_2\|^{{\mc V}_{\alpha-1}}\in (0,1]$,
$\|\varepsilon_1\|^{{\mc V}_{\alpha-1}}, \left(\frac{\|\varepsilon_1\|^{{\mc V}_{\alpha-1}}}
                                                    {\|\upsilon_2\|^{{\mc V}_{\alpha-1}}}\right)^{\frac{1}{r}}\in (0,1)$;
there exists $a^*\in \mi{atoms}(\varepsilon_1)\cup \mi{tcons}(\varepsilon_1)\cup \mi{qatoms}(\varepsilon_1)\subseteq 
                     \mi{dom}({\mc V}_{\alpha-1})\cap (\mi{atoms}(\mbb{S})\cup (\mi{tcons}(\mbb{S})\cap \overline{C}_{\mc L})\cup \mi{qatoms}(\mbb{S}))$ satisfying ${\mc V}_{\alpha-1}(a^*)\in (0,1)$;
there exists $v_a^*\in \mbb{R}^+$ satisfying $\left(\frac{\|\varepsilon_1\|^{{\mc V}_{\alpha-1}}}
                                                         {\|\upsilon_2\|^{{\mc V}_{\alpha-1}}}\right)^{\frac{1}{r}}={\mc V}_{\alpha-1}(a^*)^{v_a^*}\in (0,1)$;
$((\varepsilon_1\gle (\upsilon_2\mult \delta(\alpha-1)^r))^{\frac{1}{r}}=\varepsilon_1^{\frac{1}{r}}\gle (\upsilon_2^{\frac{1}{r}}\mult \delta(\alpha-1)^{\frac{r}{r}})=
 \varepsilon_1^{\frac{1}{r}}\gle (\upsilon_2^{\frac{1}{r}}\mult \delta(\alpha-1))\underset{\text{(\ref{eq8d})}}{\in} \mi{clo}$,
$\mbb{E}_{\alpha-1}=\emptyset$.
We get two cases for $\left(\frac{\|\varepsilon_1\|^{{\mc V}_{\alpha-1}}}
                                 {\|\upsilon_2\|^{{\mc V}_{\alpha-1}}}\right)^{\frac{1}{r}}\in (0,1)$ and $\bigfvee \mbb{D}_{\alpha-1}\underset{\text{(\ref{eq8j}c)}}{\in} [0,1]$.

Case 2.10.1.2.3.1:
$\left(\frac{\|\varepsilon_1\|^{{\mc V}_{\alpha-1}}}
            {\|\upsilon_2\|^{{\mc V}_{\alpha-1}}}\right)^{\frac{1}{r}}\leq \bigfvee \mbb{D}_{\alpha-1}$.
Then $\mbb{E}_{\alpha-1}=\emptyset$;
by (\ref{eq8j}b), $0\leq \bigfvee \mbb{DE}_{\alpha-1}\leq \sigma_{\alpha-1}\leq \bigfwedge \mbb{UE}_{\alpha-1}\leq 1$;
by (\ref{eq8j}c), $0\leq \bigfvee \mbb{D}_{\alpha-1}\leq \sigma_{\alpha-1}\leq \bigfwedge \mbb{U}_{\alpha-1}\leq 1$;
\begin{alignat*}{1}
& 0\leq \bigfvee \mbb{D}_{\alpha-1}\leq \mi{max}(\bigfvee \mbb{DE}_{\alpha-1},\bigfvee \mbb{D}_{\alpha-1})\leq \\
& \sigma_{\alpha-1}=\frac{\mi{max}(\bigfvee \mbb{DE}_{\alpha-1},\bigfvee \mbb{D}_{\alpha-1})+\mi{min}(\bigfwedge \mbb{UE}_{\alpha-1},\bigfwedge \mbb{U}_{\alpha-1})}{2}\leq \\
& \mi{min}(\bigfwedge \mbb{UE}_{\alpha-1},\bigfwedge \mbb{U}_{\alpha-1})\leq 1.              
\end{alignat*}
We get two cases for $\bigfvee \mbb{D}_{\alpha-1}$, $\left(\frac{\|\varepsilon_1\|^{{\mc V}_{\alpha-1}}}
                                                                {\|\upsilon_2\|^{{\mc V}_{\alpha-1}}}\right)^{\frac{1}{r}}$,
$\mi{max}(\bigfvee \mbb{DE}_{\alpha-1},\bigfvee \mbb{D}_{\alpha-1})$, and $\mi{min}(\bigfwedge \mbb{UE}_{\alpha-1},\bigfwedge \mbb{U}_{\alpha-1})$.

Case 2.10.1.2.3.1.1:
$\left(\frac{\|\varepsilon_1\|^{{\mc V}_{\alpha-1}}}
            {\|\upsilon_2\|^{{\mc V}_{\alpha-1}}}\right)^{\frac{1}{r}}<\bigfvee \mbb{D}_{\alpha-1}$
or $\bigfvee \mbb{D}_{\alpha-1}<\mi{max}(\bigfvee \mbb{DE}_{\alpha-1},\bigfvee \mbb{D}_{\alpha-1})$
or $\mi{max}(\bigfvee \mbb{DE}_{\alpha-1},\bigfvee \mbb{D}_{\alpha-1})<\mi{min}(\bigfwedge \mbb{UE}_{\alpha-1},\bigfwedge \mbb{U}_{\alpha-1})$.
Then $\mi{atoms}(\varepsilon_1)\cup \mi{qatoms}(\varepsilon_1), \mi{atoms}(\upsilon_2)\cup \mi{qatoms}(\upsilon_2)\subseteq \mi{dom}({\mc V}_{\alpha-1})\subseteq \mi{dom}({\mc V}_\alpha)$,
$\mi{atoms}(\varepsilon_2)\cup \mi{qatoms}(\varepsilon_2)\subseteq \mi{dom}({\mc V}_\alpha)$,
$\|\upsilon_2\|^{{\mc V}_{\alpha-1}}\in (0,1]$,
\begin{alignat*}{1}
& \left(\frac{\|\varepsilon_1\|^{{\mc V}_{\alpha-1}}}
             {\|\upsilon_2\|^{{\mc V}_{\alpha-1}}}\right)^{\frac{1}{r}}<\bigfvee \mbb{D}_{\alpha-1}\leq \mi{max}(\bigfvee \mbb{DE}_{\alpha-1},\bigfvee \mbb{D}_{\alpha-1})\leq \\
& {\mc V}_\alpha(\delta(\alpha-1))=\sigma_{\alpha-1}=\frac{\mi{max}(\bigfvee \mbb{DE}_{\alpha-1},\bigfvee \mbb{D}_{\alpha-1})+\mi{min}(\bigfwedge \mbb{UE}_{\alpha-1},\bigfwedge \mbb{U}_{\alpha-1})}{2}\leq \\
& \mi{min}(\bigfwedge \mbb{UE}_{\alpha-1},\bigfwedge \mbb{U}_{\alpha-1}) \\[1mm]
& \text{or}\ \left(\frac{\|\varepsilon_1\|^{{\mc V}_{\alpha-1}}}
                        {\|\upsilon_2\|^{{\mc V}_{\alpha-1}}}\right)^{\frac{1}{r}}\leq \bigfvee \mbb{D}_{\alpha-1}<\mi{max}(\bigfvee \mbb{DE}_{\alpha-1},\bigfvee \mbb{D}_{\alpha-1})\leq \\
& {\mc V}_\alpha(\delta(\alpha-1))=\sigma_{\alpha-1}=\frac{\mi{max}(\bigfvee \mbb{DE}_{\alpha-1},\bigfvee \mbb{D}_{\alpha-1})+\mi{min}(\bigfwedge \mbb{UE}_{\alpha-1},\bigfwedge \mbb{U}_{\alpha-1})}{2}\leq \\
& \mi{min}(\bigfwedge \mbb{UE}_{\alpha-1},\bigfwedge \mbb{U}_{\alpha-1}) \\[1mm]
& \text{or}\ \left(\frac{\|\varepsilon_1\|^{{\mc V}_{\alpha-1}}}
                        {\|\upsilon_2\|^{{\mc V}_{\alpha-1}}}\right)^{\frac{1}{r}}\leq \bigfvee \mbb{D}_{\alpha-1}\leq \mi{max}(\bigfvee \mbb{DE}_{\alpha-1},\bigfvee \mbb{D}_{\alpha-1})< \\
& {\mc V}_\alpha(\delta(\alpha-1))=\sigma_{\alpha-1}=\frac{\mi{max}(\bigfvee \mbb{DE}_{\alpha-1},\bigfvee \mbb{D}_{\alpha-1})+\mi{min}(\bigfwedge \mbb{UE}_{\alpha-1},\bigfwedge \mbb{U}_{\alpha-1})}{2}< \\
& \mi{min}(\bigfwedge \mbb{UE}_{\alpha-1},\bigfwedge \mbb{U}_{\alpha-1}); \\[1mm]                     
& \left(\frac{\|\varepsilon_1\|^{{\mc V}_{\alpha-1}}}
             {\|\upsilon_2\|^{{\mc V}_{\alpha-1}}}\right)^{\frac{1}{r}}<{\mc V}_\alpha(\delta(\alpha-1)), \\[1mm]
& \|\varepsilon_1\|^{{\mc V}_\alpha}\overset{\text{(b)}}{=\!\!=} \|\varepsilon_1\|^{{\mc V}_{\alpha-1}}=
  \|\upsilon_2\|^{{\mc V}_{\alpha-1}}\fswedge \frac{\|\varepsilon_1\|^{{\mc V}_{\alpha-1}}}
                                                   {\|\upsilon_2\|^{{\mc V}_{\alpha-1}}}=
  \|\upsilon_2\|^{{\mc V}_{\alpha-1}}\fswedge \left(\frac{\|\varepsilon_1\|^{{\mc V}_{\alpha-1}}}
                                                         {\|\upsilon_2\|^{{\mc V}_{\alpha-1}}}\right)^{\frac{r}{r}}< \\
& \|\varepsilon_2\|^{{\mc V}_\alpha}=\|\upsilon_2\mult \delta(\alpha-1)^r\|^{{\mc V}_\alpha}=
  \|\upsilon_2\|^{{\mc V}_\alpha}\fswedge {\mc V}_\alpha(\delta(\alpha-1))^r\overset{\text{(b)}}{=\!\!=}
  \|\upsilon_2\|^{{\mc V}_{\alpha-1}}\fswedge {\mc V}_\alpha(\delta(\alpha-1))^r;
\end{alignat*}
(e) holds.

Case 2.10.1.2.3.1.2:
$\bigfvee \mbb{D}_{\alpha-1}=\left(\frac{\|\varepsilon_1\|^{{\mc V}_{\alpha-1}}}
                                        {\|\upsilon_2\|^{{\mc V}_{\alpha-1}}}\right)^{\frac{1}{r}}=
 \mi{max}(\bigfvee \mbb{DE}_{\alpha-1},\bigfvee \mbb{D}_{\alpha-1})=\mi{min}(\bigfwedge \mbb{UE}_{\alpha-1},\bigfwedge \mbb{U}_{\alpha-1})$.
We have that ${\mc ICC}(\alpha)$ holds.
Then $\mbb{E}_{\alpha-1}=\emptyset$;
for $\varepsilon_2=\upsilon_2$,
there does not exist $\varepsilon_1\gle (\varepsilon_2\mult \delta(\alpha-1)^r)=\varepsilon_1\gle (\upsilon_2\mult \delta(\alpha-1)^r)\in \langle \mbb{S}\rangle\cup \mi{clo}$,
$\varepsilon_1\in \mi{GConj}_{{\mc A}^\gu}^{{\mc L}\cup \tilde{\mbb{W}}^*}\subset
                  \{\gz\}\cup \mi{GConj}_{{\mc A}^\gu}^{{\mc L}\cup \tilde{\mbb{W}}^*}=\{\gz\}\cup \mi{GConj}_{\mc A}^{{\mc L}\cup \tilde{\mbb{W}}^*}$, 
$\varepsilon_2=\upsilon_2\in \{\gu\}\cup \mi{GConj}_{{\mc A}^\gu}^{{\mc L}\cup \tilde{\mbb{W}}^*}=\{\gu\}\cup \mi{GConj}_{\mc A}^{{\mc L}\cup \tilde{\mbb{W}}^*}$,
$\mi{atoms}(\varepsilon_1)\cup \mi{qatoms}(\varepsilon_1)\subseteq \mi{dom}({\mc V}_{\alpha-1})$,
$\mi{atoms}(\varepsilon_2)\cup \mi{qatoms}(\varepsilon_2)=\mi{atoms}(\upsilon_2)\cup \mi{qatoms}(\upsilon_2)\subseteq \mi{dom}({\mc V}_{\alpha-1})$,
$\|\varepsilon_1\|^{{\mc V}_{\alpha-1}}<\|\varepsilon_2\|^{{\mc V}_{\alpha-1}}=\|\upsilon_2\|^{{\mc V}_{\alpha-1}}$,
$r\in \mbb{Q}^+$, satisfying
$\bigfvee \mbb{D}_{\alpha-1}=\mi{min}(\bigfwedge \mbb{UE}_{\alpha-1},\bigfwedge \mbb{U}_{\alpha-1})=\left(\frac{\|\varepsilon_2\|^{{\mc V}_{\alpha-1}}}
                                                                                                               {\|\varepsilon_1\|^{{\mc V}_{\alpha-1}}}\right)^{\frac{1}{r}}=
                                                                                                    \left(\frac{\|\varepsilon_1\|^{{\mc V}_{\alpha-1}}}
                                                                                                               {\|\upsilon_2\|^{{\mc V}_{\alpha-1}}}\right)^{\frac{1}{r}}$;
$\varepsilon_1\gle (\upsilon_2\mult \delta(\alpha-1)^r)\in \mi{clo}\subseteq \langle \mbb{S}\rangle\cup \mi{clo}$,
$\mi{atoms}(\varepsilon_1)\cup \mi{qatoms}(\varepsilon_1), \mi{atoms}(\upsilon_2)\cup \mi{qatoms}(\upsilon_2)\subseteq \mi{dom}({\mc V}_{\alpha-1})$,
$\|\upsilon_2\|^{{\mc V}_{\alpha-1}}\in (0,1]$,
$\|\varepsilon_1\|^{{\mc V}_{\alpha-1}}<\|\upsilon_2\|^{{\mc V}_{\alpha-1}}$, which is a contradiction.

Case 2.10.1.2.3.2:
$\bigfvee \mbb{D}_{\alpha-1}<\left(\frac{\|\varepsilon_1\|^{{\mc V}_{\alpha-1}}}
                                        {\|\upsilon_2\|^{{\mc V}_{\alpha-1}}}\right)^{\frac{1}{r}}$.
We get two cases for $\bigfvee \mbb{D}_{\alpha-1}\in [0,1]$.

Case 2.10.1.2.3.2.1:
$\bigfvee \mbb{D}_{\alpha-1}=0$.
Then $a^*\in \mi{atoms}(\varepsilon_1)\cup \mi{tcons}(\varepsilon_1)\cup \mi{qatoms}(\varepsilon_1)\subseteq 
             \mi{dom}({\mc V}_{\alpha-1})\cap (\mi{atoms}(\mbb{S})\cup (\mi{tcons}(\mbb{S})\cap \overline{C}_{\mc L})\cup \mi{qatoms}(\mbb{S}))$,
${\mc V}_{\alpha-1}(a^*)\in (0,1)$,
$\mi{atoms}(\upsilon_2)\cup \mi{qatoms}(\upsilon_2)\subseteq \mi{dom}({\mc V}_{\alpha-1})$,
$\|\upsilon_2\|^{{\mc V}_{\alpha-1}}\in (0,1]$,
\begin{equation*}
\left(\frac{\|\varepsilon_1\|^{{\mc V}_{\alpha-1}}}
           {\|\upsilon_2\|^{{\mc V}_{\alpha-1}}}\right)^{\frac{1}{r}}={\mc V}_{\alpha-1}(a^*)^{v_a^*}\in (0,1),
\end{equation*}
$v_a^*\in \mbb{R}^+$;
there exists $q_a^*\in \mbb{Q}^+$ satisfying $v_a^*<q_a^*$;
$(a^*)^{q_a^*}\in \mi{GConj}_{{\mc A}^\gu}^{{\mc L}\cup \tilde{\mbb{W}}^*}$,
$\mi{atoms}((a^*)^{q_a^*})\cup \mi{qatoms}((a^*)^{q_a^*})=\mi{atoms}(a^*)\cup \mi{qatoms}(a^*)\subseteq \{a^*\}\subseteq \mi{dom}({\mc V}_{\alpha-1})$,
$\delta(\alpha-1)\in \mi{atoms}(\mbb{S})\cup \mi{qatoms}(\mbb{S})$,
$\delta(\alpha-1)\in \mi{GConj}_{{\mc A}^\gu}^{{\mc L}\cup \tilde{\mbb{W}}^*}$,
$\delta(\alpha-1)\not\in \mi{dom}({\mc V}_{\alpha-1})\supseteq \mi{atoms}(a^*)\cup \mi{qatoms}(a^*)$,
$\delta(\alpha-1)\neq a^*$,
$(\mi{atoms}(\delta(\alpha-1))\cup \mi{tcons}(\delta(\alpha-1))\cup \mi{qatoms}(\delta(\alpha-1)))\cap (\mi{atoms}((a^*)^{q_a^*})\cup \mi{tcons}((a^*)^{q_a^*})\cup \mi{qatoms}((a^*)^{q_a^*}))=
 \{\delta(\alpha-1)\}\cap \{a^*\}=\emptyset$,
$\delta(\alpha-1)\not\in \mi{tcons}(S)\cap \overline{C}_{\mc L}$,
$\delta(\alpha-1)\not\in \mi{GConj}_{\mi{tcons}(S)\cap \overline{C}_{\mc L}}^{\mc L}$;
by (\ref{eq8l}b) for $\delta(\alpha-1)$ and $(a^*)^{q_a^*}$, either $\delta(\alpha-1)\gleq (a^*)^{q_a^*}\in \mbb{S}$ or $(a^*)^{q_a^*}\gle \delta(\alpha-1)\in \mbb{S}$;
${\mc A}^\gu=\mi{atoms}(\mbb{S})\cup \{\gu\}\cup (\mi{tcons}(\mbb{S})\cap \overline{C}_{\mc L})\cup \mi{qatoms}(\mbb{S})\subseteq
             \mi{GAtom}_{{\mc L}\cup \tilde{\mbb{W}}^*}\cup \{\gu\}\cup \overline{C}_{\mc L}\cup \mi{GQAtom}_{{\mc L}\cup \tilde{\mbb{W}}^*}$,
$\delta(\alpha-1)\gleq (a^*)^{q_a^*}, (a^*)^{q_a^*}\gle \delta(\alpha-1)\in \mi{GOrdLit}_{{\mc A}^\gu}^{{\mc L}\cup \tilde{\mbb{W}}^*}\subseteq
                                                                            \mi{GOrdLit}_{\mi{GAtom}_{{\mc L}\cup \tilde{\mbb{W}}^*}\cup \{\gu\}\cup \overline{C}_{\mc L}\cup \mi{GQAtom}_{{\mc L}\cup \tilde{\mbb{W}}^*}}^{{\mc L}\cup \tilde{\mbb{W}}^*}$,
$\delta(\alpha-1), (a^*)^{q_a^*}\not\in \{\gz,\gu\}$,
$(a^*)^{q_a^*}\not\sqsubseteq \delta(\alpha-1)$;
$\delta(\alpha-1)\gleq (a^*)^{q_a^*}$ and $(a^*)^{q_a^*}\gle \delta(\alpha-1)$ are not contradictions and tautologies;
$\gz\gle \delta(\alpha-1)\in \mbb{S}$,
$\{\gz\gle a \,|\, a\in \mi{atoms}(\varepsilon_1)\cup \mi{qatoms}(\varepsilon_1)\}\subseteq \mbb{S}$;
if $a^*\in \mi{atoms}(\varepsilon_1)\cup \mi{qatoms}(\varepsilon_1)$, $\gz\gle a^*\in \mbb{S}$;
either $\{\delta(\alpha-1)\gleq (a^*)^{q_a^*}\}\subseteq \mbb{S}$ is guarded with respect to $\mbb{S}$,
or $\{(a^*)^{q_a^*}\gle \delta(\alpha-1)\}\subseteq \mbb{S}$ is guarded with respect to $\mbb{S}$;
either $\delta(\alpha-1)\gleq (a^*)^{q_a^*}\in \langle \mbb{S}\rangle$ or $(a^*)^{q_a^*}\gle \delta(\alpha-1)\in \langle \mbb{S}\rangle$,
either $\delta(\alpha-1)\gleq (a^*)^{q_a^*}=\mi{reduced}(\delta(\alpha-1)\gleq (a^*)^{q_a^*})\in \mi{clo}$
or $(a^*)^{q_a^*}\gle \delta(\alpha-1)=\mi{reduced}((a^*)^{q_a^*}\gle \delta(\alpha-1))\in \mi{clo}$.
We get two cases for $\delta(\alpha-1)\gleq (a^*)^{q_a^*}$ and $(a^*)^{q_a^*}\gle \delta(\alpha-1)$.

Case 2.10.1.2.3.2.1.1:
$\delta(\alpha-1)\gleq (a^*)^{q_a^*}\in \mi{clo}$.
Then $\varepsilon_1^{\frac{1}{r}}\gle (\upsilon_2^{\frac{1}{r}}\mult \delta(\alpha-1))\in \mi{clo}$,
\begin{alignat*}{1}
& \mi{reduced}((\varepsilon_1^{\frac{1}{r}}\gle (\upsilon_2^{\frac{1}{r}}\mult \delta(\alpha-1)))\mult (\delta(\alpha-1)\gleq (a^*)^{q_a^*}))= \\
& \mi{reduced}((\varepsilon_1^{\frac{1}{r}}\mult \delta(\alpha-1))\gle (\upsilon_2^{\frac{1}{r}}\mult (a^*)^{q_a^*}\mult \delta(\alpha-1)))\overset{\text{(\ref{eq7h})}}{=\!\!=} \\
& \mi{reduced}(\varepsilon_1^{\frac{1}{r}}\gle (\upsilon_2^{\frac{1}{r}}\mult (a^*)^{q_a^*}))= \\
& \mi{reduced}^-(\varepsilon_1^{\frac{1}{r}}\gle (\upsilon_2^{\frac{1}{r}}\mult (a^*)^{q_a^*}))\gle
  \mi{reduced}^+(\varepsilon_1^{\frac{1}{r}}\gle (\upsilon_2^{\frac{1}{r}}\mult (a^*)^{q_a^*}))\underset{\text{(\ref{eq8c})}}{\in} \mi{clo},
\end{alignat*}
$\mi{atoms}(\upsilon_2)\cup \mi{qatoms}(\upsilon_2), \mi{atoms}(a^*)\cup \mi{qatoms}(a^*)\subseteq \mi{dom}({\mc V}_{\alpha-1})$,
$\mi{atoms}(\mi{reduced}^-(\varepsilon_1^{\frac{1}{r}}\gle (\upsilon_2^{\frac{1}{r}}\mult (a^*)^{q_a^*})))\cup\linebreak[4]
 \mi{qatoms}(\mi{reduced}^-(\varepsilon_1^{\frac{1}{r}}\gle (\upsilon_2^{\frac{1}{r}}\mult (a^*)^{q_a^*})))\underset{\text{(\ref{eq7a})}}{\subseteq}
 \mi{atoms}(\varepsilon_1^{\frac{1}{r}})\cup \mi{qatoms}(\varepsilon_1^{\frac{1}{r}})=\mi{atoms}(\varepsilon_1)\cup \mi{qatoms}(\varepsilon_1)\subseteq \mi{dom}({\mc V}_{\alpha-1})$,
$\mi{atoms}(\mi{reduced}^+(\varepsilon_1^{\frac{1}{r}}\gle (\upsilon_2^{\frac{1}{r}}\mult (a^*)^{q_a^*})))\cup
 \mi{qatoms}(\mi{reduced}^+(\varepsilon_1^{\frac{1}{r}}\gle (\upsilon_2^{\frac{1}{r}}\mult (a^*)^{q_a^*})))\underset{\text{(\ref{eq7b})}}{\subseteq}
 \mi{atoms}(\upsilon_2^{\frac{1}{r}}\mult (a^*)^{q_a^*})\cup \mi{qatoms}(\upsilon_2^{\frac{1}{r}}\mult (a^*)^{q_a^*})=
 \mi{atoms}(\upsilon_2)\cup \mi{qatoms}(\upsilon_2)\cup \mi{atoms}(a^*)\cup \mi{qatoms}(a^*)\subseteq \mi{dom}({\mc V}_{\alpha-1})$;
by the induction hypothesis for $\alpha-1$, 
$\|\mi{reduced}^-(\varepsilon_1^{\frac{1}{r}}\gle (\upsilon_2^{\frac{1}{r}}\mult (a^*)^{q_a^*}))\|^{{\mc V}_{\alpha-1}}\underset{\text{(e)}}{<}
 \|\mi{reduced}^+(\varepsilon_1^{\frac{1}{r}}\gle (\upsilon_2^{\frac{1}{r}}\mult (a^*)^{q_a^*}))\|^{{\mc V}_{\alpha-1}}$;
$\|\varepsilon_1\|^{{\mc V}_{\alpha-1}}\in (0,1)$,
$\|\varepsilon_1^{\frac{1}{r}}\|^{{\mc V}_{\alpha-1}}=\left(\|\varepsilon_1\|^{{\mc V}_{\alpha-1}}\right)^{\frac{1}{r}}\in (0,1)$,
$\|\upsilon_2\|^{{\mc V}_{\alpha-1}}\in (0,1]$,
$\|\upsilon_2^{\frac{1}{r}}\|^{{\mc V}_{\alpha-1}}=\left(\|\upsilon_2\|^{{\mc V}_{\alpha-1}}\right)^{\frac{1}{r}}\in (0,1]$,
$\|\varepsilon_1^{\frac{1}{r}}\|^{{\mc V}_{\alpha-1}}=\left(\|\varepsilon_1\|^{{\mc V}_{\alpha-1}}\right)^{\frac{1}{r}}\underset{\text{(\ref{eq7iiii})}}{<}
 \|\upsilon_2^{\frac{1}{r}}\mult (a^*)^{q_a^*}\|^{{\mc V}_{\alpha-1}}=\left(\|\upsilon_2\|^{{\mc V}_{\alpha-1}}\right)^{\frac{1}{r}}\fswedge {\mc V}_{\alpha-1}(a^*)^{q_a^*}$,
$\frac{\left(\|\varepsilon_1\|^{{\mc V}_{\alpha-1}}\right)^{\frac{1}{r}}}
      {\left(\|\upsilon_2\|^{{\mc V}_{\alpha-1}}\right)^{\frac{1}{r}}}=\left(\frac{\|\varepsilon_1\|^{{\mc V}_{\alpha-1}}}
                                                                                  {\|\upsilon_2\|^{{\mc V}_{\alpha-1}}}\right)^{\frac{1}{r}}={\mc V}_{\alpha-1}(a^*)^{v_a^*}<
 {\mc V}_{\alpha-1}(a^*)^{q_a^*}$,
${\mc V}_{\alpha-1}(a^*)\in (0,1)$,
$q_a^*<v_a^*$, which is a contradiction with $v_a^*<q_a^*$.

Case 2.10.1.2.3.2.1.2:
$(a^*)^{q_a^*}\gle \delta(\alpha-1)\in \mi{clo}$.
Then $\mi{atoms}((a^*)^{q_a^*})\cup \mi{qatoms}((a^*)^{q_a^*})\subseteq \mi{dom}({\mc V}_{\alpha-1})$,
$\|(a^*)^{q_a^*}\|^{{\mc V}_{\alpha-1}}={\mc V}_{\alpha-1}(a^*)^{q_a^*}\in \mbb{D}_{\alpha-1}$,
${\mc V}_{\alpha-1}(a^*)\in (0,1)$,
$\|(a^*)^{q_a^*}\|^{{\mc V}_{\alpha-1}}={\mc V}_{\alpha-1}(a^*)^{q_a^*}\in (0,1)$, which is a contradiction with $\|(a^*)^{q_a^*}\|^{{\mc V}_{\alpha-1}}=\bigfvee \mbb{D}_{\alpha-1}=0$.

Case 2.10.1.2.3.2.2:
$\bigfvee \mbb{D}_{\alpha-1}\in (0,1]$.
Then $a^*\in \mi{atoms}(\varepsilon_1)\cup \mi{tcons}(\varepsilon_1)\cup \mi{qatoms}(\varepsilon_1)\subseteq 
             \mi{dom}({\mc V}_{\alpha-1})\cap (\mi{atoms}(\mbb{S})\cup (\mi{tcons}(\mbb{S})\cap \overline{C}_{\mc L})\cup \mi{qatoms}(\mbb{S}))$,
${\mc V}_{\alpha-1}(a^*)\in (0,1)$;
there exists $w_a^*\in \mbb{R}_0^+$ satisfying $\bigfvee \mbb{D}_{\alpha-1}={\mc V}_{\alpha-1}(a^*)^{w_a^*}\in (0,1]$;
$\mi{atoms}(\upsilon_2)\cup \mi{qatoms}(\upsilon_2)\subseteq \mi{dom}({\mc V}_{\alpha-1})$,
$\|\upsilon_2\|^{{\mc V}_{\alpha-1}}\in (0,1]$,
\begin{equation*}
\bigfvee \mbb{D}_{\alpha-1}={\mc V}_{\alpha-1}(a^*)^{w_a^*}<\left(\frac{\|\varepsilon_1\|^{{\mc V}_{\alpha-1}}}
                                                                       {\|\upsilon_2\|^{{\mc V}_{\alpha-1}}}\right)^{\frac{1}{r}}={\mc V}_{\alpha-1}(a^*)^{v_a^*}\in (0,1),
\end{equation*}
$v_a^*\in \mbb{R}^+$,
$v_a^*<w_a^*$;
there exists $q_a^*\in \mbb{Q}^+$ satisfying $v_a^*<q_a^*<w_a^*$;
$(a^*)^{q_a^*}\in \mi{GConj}_{{\mc A}^\gu}^{{\mc L}\cup \tilde{\mbb{W}}^*}$,
$\mi{atoms}((a^*)^{q_a^*})\cup \mi{qatoms}((a^*)^{q_a^*})=\mi{atoms}(a^*)\cup \mi{qatoms}(a^*)\subseteq \{a^*\}\subseteq \mi{dom}({\mc V}_{\alpha-1})$,
$\delta(\alpha-1)\in \mi{atoms}(\mbb{S})\cup \mi{qatoms}(\mbb{S})$,
$\delta(\alpha-1)\in \mi{GConj}_{{\mc A}^\gu}^{{\mc L}\cup \tilde{\mbb{W}}^*}$,
$\delta(\alpha-1)\not\in \mi{dom}({\mc V}_{\alpha-1})\supseteq \mi{atoms}(a^*)\cup \mi{qatoms}(a^*)$,
$\delta(\alpha-1)\neq a^*$,
$(\mi{atoms}(\delta(\alpha-1))\cup \mi{tcons}(\delta(\alpha-1))\cup \mi{qatoms}(\delta(\alpha-1)))\cap (\mi{atoms}((a^*)^{q_a^*})\cup \mi{tcons}((a^*)^{q_a^*})\cup \mi{qatoms}((a^*)^{q_a^*}))=
 \{\delta(\alpha-1)\}\cap \{a^*\}=\emptyset$,
$\delta(\alpha-1)\not\in \mi{tcons}(S)\cap \overline{C}_{\mc L}$,
$\delta(\alpha-1)\not\in \mi{GConj}_{\mi{tcons}(S)\cap \overline{C}_{\mc L}}^{\mc L}$;
by (\ref{eq8l}b) for $\delta(\alpha-1)$ and $(a^*)^{q_a^*}$, either $\delta(\alpha-1)\gleq (a^*)^{q_a^*}\in \mbb{S}$ or $(a^*)^{q_a^*}\gle \delta(\alpha-1)\in \mbb{S}$;
${\mc A}^\gu=\mi{atoms}(\mbb{S})\cup \{\gu\}\cup (\mi{tcons}(\mbb{S})\cap \overline{C}_{\mc L})\cup \mi{qatoms}(\mbb{S})\subseteq
             \mi{GAtom}_{{\mc L}\cup \tilde{\mbb{W}}^*}\cup \{\gu\}\cup \overline{C}_{\mc L}\cup \mi{GQAtom}_{{\mc L}\cup \tilde{\mbb{W}}^*}$,
$\delta(\alpha-1)\gleq (a^*)^{q_a^*}, (a^*)^{q_a^*}\gle \delta(\alpha-1)\in \mi{GOrdLit}_{{\mc A}^\gu}^{{\mc L}\cup \tilde{\mbb{W}}^*}\subseteq
                                                                            \mi{GOrdLit}_{\mi{GAtom}_{{\mc L}\cup \tilde{\mbb{W}}^*}\cup \{\gu\}\cup \overline{C}_{\mc L}\cup \mi{GQAtom}_{{\mc L}\cup \tilde{\mbb{W}}^*}}^{{\mc L}\cup \tilde{\mbb{W}}^*}$,
$\delta(\alpha-1), (a^*)^{q_a^*}\not\in \{\gz,\gu\}$,
$(a^*)^{q_a^*}\not\sqsubseteq \delta(\alpha-1)$;
$\delta(\alpha-1)\gleq (a^*)^{q_a^*}$ and $(a^*)^{q_a^*}\gle \delta(\alpha-1)$ are not contradictions and tautologies;
$\gz\gle \delta(\alpha-1)\in \mbb{S}$,
$\{\gz\gle a \,|\, a\in \mi{atoms}(\varepsilon_1)\cup \mi{qatoms}(\varepsilon_1)\}\subseteq \mbb{S}$;
if $a^*\in \mi{atoms}(\varepsilon_1)\cup \mi{qatoms}(\varepsilon_1)$, $\gz\gle a^*\in \mbb{S}$;
either $\{\delta(\alpha-1)\gleq (a^*)^{q_a^*}\}\subseteq \mbb{S}$ is guarded with respect to $\mbb{S}$,
or $\{(a^*)^{q_a^*}\gle \delta(\alpha-1)\}\subseteq \mbb{S}$ is guarded with respect to $\mbb{S}$;
either $\delta(\alpha-1)\gleq (a^*)^{q_a^*}\in \langle \mbb{S}\rangle$ or $(a^*)^{q_a^*}\gle \delta(\alpha-1)\in \langle \mbb{S}\rangle$,
either $\delta(\alpha-1)\gleq (a^*)^{q_a^*}=\mi{reduced}(\delta(\alpha-1)\gleq (a^*)^{q_a^*})\in \mi{clo}$
or $(a^*)^{q_a^*}\gle \delta(\alpha-1)=\mi{reduced}((a^*)^{q_a^*}\gle \delta(\alpha-1))\in \mi{clo}$.
We get two cases for $\delta(\alpha-1)\gleq (a^*)^{q_a^*}$ and $(a^*)^{q_a^*}\gle \delta(\alpha-1)$.

Case 2.10.1.2.3.2.2.1:
$\delta(\alpha-1)\gleq (a^*)^{q_a^*}\in \mi{clo}$.
This case is the same as Case 2.10.1.2.3.2.1.1.

Case 2.10.1.2.3.2.2.2:
$(a^*)^{q_a^*}\gle \delta(\alpha-1)\in \mi{clo}$.
Then $\mi{atoms}((a^*)^{q_a^*})\cup \mi{qatoms}((a^*)^{q_a^*})\subseteq \mi{dom}({\mc V}_{\alpha-1})$,
$\|(a^*)^{q_a^*}\|^{{\mc V}_{\alpha-1}}={\mc V}_{\alpha-1}(a^*)^{q_a^*}\in \mbb{D}_{\alpha-1}$,
${\mc V}_{\alpha-1}(a^*)^{q_a^*}\leq \bigfvee \mbb{D}_{\alpha-1}={\mc V}_{\alpha-1}(a^*)^{w_a^*}$,
${\mc V}_{\alpha-1}(a^*)\in (0,1)$,
$w_a^*\leq q_a^*$, which is a contradiction with $q_a^*<w_a^*$.

Case 2.10.2:
$\mbb{E}_{\alpha-1}\neq \emptyset$.
Then, by (\ref{eq8g}), there exists $\delta(\alpha-1)^{r^*}\geql \varepsilon^*\in \langle \mbb{S}\rangle\cup \mi{clo}$,
$r^*\in \mbb{Q}^+$, $\varepsilon^*\in \{\gz,\gu\}\cup \mi{GConj}_{\mc A}^{{\mc L}\cup \tilde{\mbb{W}}^*}$,
$\mi{atoms}(\varepsilon^*)\cup \mi{qatoms}(\varepsilon^*)\subseteq \mi{dom}({\mc V}_{\alpha-1})$, such that
$\sigma_{\alpha-1}=\left(\|\varepsilon^*\|^{{\mc V}_{\alpha-1}}\right)^{\frac{1}{r^*}}\in [0,1]$.
We distinguish two cases for $\delta(\alpha-1)^{r^*}\geql \varepsilon^*\in \langle \mbb{S}\rangle\cup \mi{clo}$.

Case 2.10.2.1:
$\delta(\alpha-1)^{r^*}\geql \varepsilon^*\in \langle \mbb{S}\rangle-\mi{clo}$.
Then either $\delta(\alpha-1)\in \mi{atoms}(\varepsilon_1)\cup \mi{qatoms}(\varepsilon_1)$ or $\delta(\alpha-1)\in \mi{atoms}(\varepsilon_2)\cup \mi{qatoms}(\varepsilon_2)$,
$\varepsilon_1\diamond \varepsilon_2\in \mi{clo}$;
there exist $\{l_0,\dots,l_n\}\subseteq \mbb{S}$ being guarded with respect to $\mbb{S}$,
$\langle l_0\rangle,\dots,\langle l_n\rangle\in \langle \mbb{S}\rangle$, $r_0,\dots,r_n\in \mbb{Q}^+$ satisfying
$\varepsilon_1\diamond \varepsilon_2=\mi{reduced}(\bigmult_{i=0}^n \langle l_i\rangle^{r_i})\in \mi{clo}$;
$\delta(\alpha-1)\in \mi{atoms}(\mbb{S})\cup \mi{qatoms}(\mbb{S})$,
$\mi{atoms}(\delta(\alpha-1))\cup \mi{qatoms}(\delta(\alpha-1))\subseteq 
 \mi{atoms}(\mi{reduced}(\bigmult_{i=0}^n \langle l_i\rangle^{r_i}))\cup \mi{qatoms}(\mi{reduced}(\bigmult_{i=0}^n \langle l_i\rangle^{r_i}))\underset{\text{(\ref{eq7g})}}{\subseteq}
 \mi{atoms}(\bigmult_{i=0}^n \langle l_i\rangle^{r_i})\cup \mi{qatoms}(\bigmult_{i=0}^n \langle l_i\rangle^{r_i})=
 \mi{atoms}(l_0,\dots,l_n)\cup \mi{qatoms}(l_0,\dots,l_n)$,
$\{\gz\gle a \,|\, a\in \mi{atoms}(\delta(\alpha-1))\cup \mi{qatoms}(\delta(\alpha-1))\}\subseteq \{\gz\gle a \,|\, a\in \mi{atoms}(l_0,\dots,l_n)\cup \mi{qatoms}(l_0,\dots,l_n)\}\subseteq \mbb{S}$,
$\gz\gle \delta(\alpha-1)\in \mbb{S}$, 
$\delta(\alpha-1)^{r^*}\in \mi{GConj}_{{\mc A}^\gu}^{{\mc L}\cup \tilde{\mbb{W}}^*}=\mi{GConj}_{\mc A}^{{\mc L}\cup \tilde{\mbb{W}}^*}$.
We get three cases for $\varepsilon^*$.

Case 2.10.2.1.1:
$\varepsilon^*=\gz$.
Then $\gz\gle \delta(\alpha-1)\in \mbb{S}$,
$\delta(\alpha-1)^{r^*}\geql \varepsilon^*=\delta(\alpha-1)^{r^*}\geql \gz\in \langle \mbb{S}\rangle$,
$\delta(\alpha-1)^{r^*}\geql \gz\in \mbb{S}$;
there exists a contradiction of $\mbb{S}$, which is a contradiction that there does not exist a contradiction of $\mbb{S}$.

Case 2.10.2.1.2:
There exists $a^*\in \mi{atoms}(\varepsilon^*)\cup \mi{qatoms}(\varepsilon^*)$ such that $a^*\geql \gz\in \mbb{S}$.
Then $\gz\gle \delta(\alpha-1)\in \mbb{S}$,
$\varepsilon^*\not\in \{\gz,\gu\}$,
$\varepsilon^*\in \mi{GConj}_{\mc A}^{{\mc L}\cup \tilde{\mbb{W}}^*}$,
$\delta(\alpha-1)^{r^*}\geql \varepsilon^*\in \langle \mbb{S}\rangle$,
$\delta(\alpha-1)^{r^*}\geql \varepsilon^*\in \mbb{S}$;
there exists a contradiction of $\mbb{S}$, which is a contradiction that there does not exist a contradiction of $\mbb{S}$.

Case 2.10.2.1.3:
$\varepsilon^*\neq \gz$, and for all $a\in \mi{atoms}(\varepsilon^*)\cup \mi{qatoms}(\varepsilon^*)$, $a\geql \gz\not\in \mbb{S}$.
Then $\delta(\alpha-1)^{r^*}\geql \varepsilon^*\in \langle \mbb{S}\rangle-\mi{clo}$,
$\varepsilon^*\in \{\gu\}\cup \mi{GConj}_{{\mc A}^\gu}^{{\mc L}\cup \tilde{\mbb{W}}^*}=\{\gu\}\cup \mi{GConj}_{\mc A}^{{\mc L}\cup \tilde{\mbb{W}}^*}$,
${\mc A}^\gu=\mi{atoms}(\mbb{S})\cup \{\gu\}\cup (\mi{tcons}(\mbb{S})\cap \overline{C}_{\mc L})\cup \mi{qatoms}(\mbb{S})\subseteq
             \mi{GAtom}_{{\mc L}\cup \tilde{\mbb{W}}^*}\cup \{\gu\}\cup \overline{C}_{\mc L}\cup \mi{GQAtom}_{{\mc L}\cup \tilde{\mbb{W}}^*}$,
$\delta(\alpha-1)^{r^*}\geql \varepsilon^*\in \mi{GOrdLit}_{{\mc A}^\gu}^{{\mc L}\cup \tilde{\mbb{W}}^*}\subseteq
                                              \mi{GOrdLit}_{\mi{GAtom}_{{\mc L}\cup \tilde{\mbb{W}}^*}\cup \{\gu\}\cup \overline{C}_{\mc L}\cup \mi{GQAtom}_{{\mc L}\cup \tilde{\mbb{W}}^*}}^{{\mc L}\cup \tilde{\mbb{W}}^*}$,
$\delta(\alpha-1)\in \mi{atoms}(\mbb{S})\cup \mi{qatoms}(\mbb{S})$,
$\delta(\alpha-1)\not\in \mi{dom}({\mc V}_{\alpha-1})\supseteq \mi{atoms}(\varepsilon^*)\cup \mi{qatoms}(\varepsilon^*)$,
$\delta(\alpha-1)^{r^*}\neq \varepsilon^*$;
$\delta(\alpha-1)^{r^*}\geql \varepsilon^*$ is not a contradiction or a tautology;
$\gz\gle \delta(\alpha-1)\in \mbb{S}$,
$\mi{atoms}(\varepsilon^*)\cup \mi{tcons}(\varepsilon^*)\cup \mi{qatoms}(\varepsilon^*)\subseteq {\mc A}^\gu=\mi{atoms}(\mbb{S})\cup \{\gu\}\cup (\mi{tcons}(\mbb{S})\cap \overline{C}_{\mc L})\cup \mi{qatoms}(\mbb{S})$;
for all $a\in \mi{atoms}(\varepsilon^*)\cup \mi{qatoms}(\varepsilon^*)\subseteq \mi{atoms}(\mbb{S})\cup \mi{qatoms}(\mbb{S})$, $\gz\gle a\underset{\text{(\ref{eq8az})}}{\in} \mbb{S}$;
$\{\delta(\alpha-1)^{r^*}\geql \varepsilon^*\}\subseteq \mbb{S}$ is guarded with respect to $\mbb{S}$;
$\delta(\alpha-1)^{r^*}\geql \varepsilon^*=\mi{reduced}(\delta(\alpha-1)^{r^*}\geql \varepsilon^*)\in \mi{clo}$, which is a contradiction with $\delta(\alpha-1)^{r^*}\geql \varepsilon^*\not\in \mi{clo}$.

Case 2.10.2.2:
$\delta(\alpha-1)^{r^*}\geql \varepsilon^*\in \mi{clo}$.
Then $\delta(\alpha-1)\in \mi{atoms}(\mbb{S})\cup \mi{qatoms}(\mbb{S})$,
$\delta(\alpha-1)\in \mi{GConj}_{{\mc A}^\gu}^{{\mc L}\cup \tilde{\mbb{W}}^*}$,
either $\delta(\alpha-1)\in \mi{atoms}(\varepsilon_1)\cup \mi{qatoms}(\varepsilon_1)$ or $\delta(\alpha-1)\in \mi{atoms}(\varepsilon_2)\cup \mi{qatoms}(\varepsilon_2)$. 
We distinguish two cases for $\mi{atoms}(\varepsilon_1)\cup \mi{qatoms}(\varepsilon_1)$ and $\mi{atoms}(\varepsilon_2)\cup \mi{qatoms}(\varepsilon_2)$.

Case 2.10.2.2.1:
$\delta(\alpha-1)\in \mi{atoms}(\varepsilon_1)\cup \mi{qatoms}(\varepsilon_1)$ and $\delta(\alpha-1)\not\in \mi{atoms}(\varepsilon_2)\cup \mi{qatoms}(\varepsilon_2)$.
Then $\varepsilon_1=\upsilon_1\mult \delta(\alpha-1)^r\in \mi{GConj}_{{\mc A}^\gu}^{{\mc L}\cup \tilde{\mbb{W}}^*}$, $\upsilon_1\in \{\gu\}\cup \mi{GConj}_{{\mc A}^\gu}^{{\mc L}\cup \tilde{\mbb{W}}^*}$, $r\in \mbb{Q}^+$,
$\delta(\alpha-1)\not\in \mi{atoms}(\upsilon_1)\cup \mi{qatoms}(\upsilon_1)\subseteq \mi{atoms}(\varepsilon_1)\cup \mi{qatoms}(\varepsilon_1)\subseteq \mi{dom}({\mc V}_{\alpha-1})\cup \{\delta(\alpha-1)\}$,
$\delta(\alpha-1)\not\in \mi{dom}({\mc V}_{\alpha-1})$,
$\mi{atoms}(\upsilon_1)\cup \mi{qatoms}(\upsilon_1)=(\mi{atoms}(\upsilon_1)\cup \mi{qatoms}(\upsilon_1))-\{\delta(\alpha-1)\}\subseteq 
                                                    (\mi{dom}({\mc V}_{\alpha-1})\cup \{\delta(\alpha-1)\})-\{\delta(\alpha-1)\}=
                                                    (\mi{dom}({\mc V}_{\alpha-1})-\{\delta(\alpha-1)\})\cup (\{\delta(\alpha-1)\}-\{\delta(\alpha-1)\})=
                                                    \mi{dom}({\mc V}_{\alpha-1})$,
$\delta(\alpha-1)\not\in \mi{atoms}(\varepsilon_2)\cup \mi{qatoms}(\varepsilon_2)\subseteq \mi{dom}({\mc V}_{\alpha-1})\cup \{\delta(\alpha-1)\}$,
$\mi{atoms}(\varepsilon_2)\cup \mi{qatoms}(\varepsilon_2)=(\mi{atoms}(\varepsilon_2)\cup \mi{qatoms}(\varepsilon_2))-\{\delta(\alpha-1)\}\subseteq
                                                          (\mi{dom}({\mc V}_{\alpha-1})\cup \{\delta(\alpha-1)\})-\{\delta(\alpha-1)\}=
                                                          \mi{dom}({\mc V}_{\alpha-1})$.
We get three cases for $\diamond\in \{\geql,\gleq,\gle\}$.

Case 2.10.2.2.1.1:
$\diamond=\geql$.
Then $\varepsilon_1\diamond \varepsilon_2=(\upsilon_1\mult \delta(\alpha-1)^r)\geql \varepsilon_2\in \mi{clo}$,
$((\upsilon_1\mult \delta(\alpha-1)^r)\geql \varepsilon_2)^{\frac{1}{r}}=(\upsilon_1^{\frac{1}{r}}\mult \delta(\alpha-1)^{\frac{r}{r}})\geql \varepsilon_2^{\frac{1}{r}}=
 (\upsilon_1^{\frac{1}{r}}\mult \delta(\alpha-1))\geql \varepsilon_2^{\frac{1}{r}}\underset{\text{(\ref{eq8d})}}{\in} \mi{clo}$,
$\delta(\alpha-1)^{r^*}\geql \varepsilon^*\in \mi{clo}$,
$\varepsilon^*\geql \delta(\alpha-1)^{r^*}\underset{\text{(\ref{eq8b})}}{\in} \mi{clo}$,
$(\varepsilon^*\geql \delta(\alpha-1)^{r^*})^{\frac{1}{r^*}}=(\varepsilon^*)^{\frac{1}{r^*}}\geql \delta(\alpha-1)^{\frac{r^*}{r^*}}=
 (\varepsilon^*)^{\frac{1}{r^*}}\geql \delta(\alpha-1)\underset{\text{(\ref{eq8d})}}{\in} \mi{clo}$,
\begin{alignat*}{1}
& \mi{reduced}(((\upsilon_1^{\frac{1}{r}}\mult \delta(\alpha-1))\geql \varepsilon_2^{\frac{1}{r}})\mult ((\varepsilon^*)^{\frac{1}{r^*}}\geql \delta(\alpha-1)))= \\
& \mi{reduced}((\upsilon_1^{\frac{1}{r}}\mult (\varepsilon^*)^{\frac{1}{r^*}}\mult \delta(\alpha-1))\geql (\varepsilon_2^{\frac{1}{r}}\mult \delta(\alpha-1)))\overset{\text{(\ref{eq7h})}}{=\!\!=} \\
& \mi{reduced}((\upsilon_1^{\frac{1}{r}}\mult (\varepsilon^*)^{\frac{1}{r^*}})\geql \varepsilon_2^{\frac{1}{r}})= \\
& \mi{reduced}^-((\upsilon_1^{\frac{1}{r}}\mult (\varepsilon^*)^{\frac{1}{r^*}})\geql \varepsilon_2^{\frac{1}{r}})\geql 
  \mi{reduced}^+((\upsilon_1^{\frac{1}{r}}\mult (\varepsilon^*)^{\frac{1}{r^*}})\geql \varepsilon_2^{\frac{1}{r}})\underset{\text{(\ref{eq8c})}}{\in} \mi{clo},
\end{alignat*}
$\mi{atoms}(\varepsilon^*)\cup \mi{qatoms}(\varepsilon^*), \mi{atoms}(\upsilon_1)\cup \mi{qatoms}(\upsilon_1)\subseteq \mi{dom}({\mc V}_{\alpha-1})\subseteq \mi{dom}({\mc V}_\alpha)$,
$\mi{atoms}(\mi{reduced}^-((\upsilon_1^{\frac{1}{r}}\mult (\varepsilon^*)^{\frac{1}{r^*}})\geql \varepsilon_2^{\frac{1}{r}}))\cup 
 \mi{qatoms}(\mi{reduced}^-((\upsilon_1^{\frac{1}{r}}\mult (\varepsilon^*)^{\frac{1}{r^*}})\geql \varepsilon_2^{\frac{1}{r}}))\underset{\text{(\ref{eq7a})}}{\subseteq}
 \mi{atoms}(\upsilon_1^{\frac{1}{r}}\mult (\varepsilon^*)^{\frac{1}{r^*}})\cup \mi{qatoms}(\upsilon_1^{\frac{1}{r}}\mult (\varepsilon^*)^{\frac{1}{r^*}})=
 \mi{atoms}(\upsilon_1)\cup \mi{qatoms}(\upsilon_1)\cup \mi{atoms}(\varepsilon^*)\cup \mi{qatoms}(\varepsilon^*)\subseteq \mi{dom}({\mc V}_{\alpha-1})$,
$\mi{atoms}(\mi{reduced}^+((\upsilon_1^{\frac{1}{r}}\mult (\varepsilon^*)^{\frac{1}{r^*}})\geql \varepsilon_2^{\frac{1}{r}}))\cup
 \mi{qatoms}(\mi{reduced}^+((\upsilon_1^{\frac{1}{r}}\mult (\varepsilon^*)^{\frac{1}{r^*}})\geql \varepsilon_2^{\frac{1}{r}}))\underset{\text{(\ref{eq7b})}}{\subseteq}
 \mi{atoms}(\varepsilon_2^{\frac{1}{r}})\cup \mi{qatoms}(\varepsilon_2^{\frac{1}{r}})=\mi{atoms}(\varepsilon_2)\cup \mi{qatoms}(\varepsilon_2)\subseteq \mi{dom}({\mc V}_{\alpha-1})\subseteq \mi{dom}({\mc V}_\alpha)$;
by the induction hypothesis for $\alpha-1$, 
$\|\mi{reduced}^-((\upsilon_1^{\frac{1}{r}}\mult (\varepsilon^*)^{\frac{1}{r^*}})\geql \varepsilon_2^{\frac{1}{r}})\|^{{\mc V}_{\alpha-1}}\overset{\text{(c)}}{=\!\!=}
 \|\mi{reduced}^+((\upsilon_1^{\frac{1}{r}}\mult (\varepsilon^*)^{\frac{1}{r^*}})\geql \varepsilon_2^{\frac{1}{r}})\|^{{\mc V}_{\alpha-1}}$;
\begin{alignat*}{1}
& \|\upsilon_1^{\frac{1}{r}}\mult (\varepsilon^*)^{\frac{1}{r^*}}\|^{{\mc V}_{\alpha-1}}=
  \left(\|\upsilon_1\|^{{\mc V}_{\alpha-1}}\right)^{\frac{1}{r}}\fswedge \left(\|\varepsilon^*\|^{{\mc V}_{\alpha-1}}\right)^{\frac{1}{r^*}}\overset{\text{(\ref{eq7ii})}}{=\!\!=} 
  \|\varepsilon_2^{\frac{1}{r}}\|^{{\mc V}_{\alpha-1}}=\left(\|\varepsilon_2\|^{{\mc V}_{\alpha-1}}\right)^{\frac{1}{r}}, \\[1mm]
& \|\varepsilon_1\|^{{\mc V}_\alpha}=\|\upsilon_1\mult \delta(\alpha-1)^r\|^{{\mc V}_\alpha}=
  \|\upsilon_1\|^{{\mc V}_\alpha}\fswedge {\mc V}_\alpha(\delta(\alpha-1))^r\overset{\text{(b)}}{=\!\!=}
  \|\upsilon_1\|^{{\mc V}_{\alpha-1}}\fswedge \sigma_{\alpha-1}^r= \\
& \|\upsilon_1\|^{{\mc V}_{\alpha-1}}\fswedge \left(\|\varepsilon^*\|^{{\mc V}_{\alpha-1}}\right)^{\frac{r}{r^*}}=
  \|\varepsilon_2\|^{{\mc V}_{\alpha-1}}\overset{\text{(b)}}{=\!\!=} \|\varepsilon_2\|^{{\mc V}_\alpha};
\end{alignat*}
(c) holds.

Case 2.10.2.2.1.2:
$\diamond=\gleq$.
Then $\varepsilon_1\diamond \varepsilon_2=(\upsilon_1\mult \delta(\alpha-1)^r)\gleq \varepsilon_2\in \mi{clo}$,
$((\upsilon_1\mult \delta(\alpha-1)^r)\gleq \varepsilon_2)^{\frac{1}{r}}=(\upsilon_1^{\frac{1}{r}}\mult \delta(\alpha-1)^{\frac{r}{r}})\gleq \varepsilon_2^{\frac{1}{r}}=
 (\upsilon_1^{\frac{1}{r}}\mult \delta(\alpha-1))\gleq \varepsilon_2^{\frac{1}{r}}\underset{\text{(\ref{eq8d})}}{\in} \mi{clo}$,
$\delta(\alpha-1)^{r^*}\geql \varepsilon^*\in \mi{clo}$,
$\varepsilon^*\geql \delta(\alpha-1)^{r^*}\underset{\text{(\ref{eq8b})}}{\in} \mi{clo}$,
$(\varepsilon^*\geql \delta(\alpha-1)^{r^*})^{\frac{1}{r^*}}=(\varepsilon^*)^{\frac{1}{r^*}}\geql \delta(\alpha-1)^{\frac{r^*}{r^*}}=
 (\varepsilon^*)^{\frac{1}{r^*}}\geql \delta(\alpha-1)\underset{\text{(\ref{eq8d})}}{\in} \mi{clo}$,
\begin{alignat*}{1}
& \mi{reduced}(((\upsilon_1^{\frac{1}{r}}\mult \delta(\alpha-1))\gleq \varepsilon_2^{\frac{1}{r}})\mult ((\varepsilon^*)^{\frac{1}{r^*}}\geql \delta(\alpha-1)))= \\
& \mi{reduced}((\upsilon_1^{\frac{1}{r}}\mult (\varepsilon^*)^{\frac{1}{r^*}}\mult \delta(\alpha-1))\gleq (\varepsilon_2^{\frac{1}{r}}\mult \delta(\alpha-1)))\overset{\text{(\ref{eq7h})}}{=\!\!=} \\
& \mi{reduced}((\upsilon_1^{\frac{1}{r}}\mult (\varepsilon^*)^{\frac{1}{r^*}})\gleq \varepsilon_2^{\frac{1}{r}})= \\
& \mi{reduced}^-((\upsilon_1^{\frac{1}{r}}\mult (\varepsilon^*)^{\frac{1}{r^*}})\gleq \varepsilon_2^{\frac{1}{r}})\gleq 
  \mi{reduced}^+((\upsilon_1^{\frac{1}{r}}\mult (\varepsilon^*)^{\frac{1}{r^*}})\gleq \varepsilon_2^{\frac{1}{r}})\underset{\text{(\ref{eq8c})}}{\in} \mi{clo},
\end{alignat*}
$\mi{atoms}(\varepsilon^*)\cup \mi{qatoms}(\varepsilon^*), \mi{atoms}(\upsilon_1)\cup \mi{qatoms}(\upsilon_1)\subseteq \mi{dom}({\mc V}_{\alpha-1})\subseteq \mi{dom}({\mc V}_\alpha)$,
$\mi{atoms}(\mi{reduced}^-((\upsilon_1^{\frac{1}{r}}\mult (\varepsilon^*)^{\frac{1}{r^*}})\gleq \varepsilon_2^{\frac{1}{r}}))\cup 
 \mi{qatoms}(\mi{reduced}^-((\upsilon_1^{\frac{1}{r}}\mult (\varepsilon^*)^{\frac{1}{r^*}})\gleq \varepsilon_2^{\frac{1}{r}}))\underset{\text{(\ref{eq7a})}}{\subseteq}
 \mi{atoms}(\upsilon_1^{\frac{1}{r}}\mult (\varepsilon^*)^{\frac{1}{r^*}})\cup \mi{qatoms}(\upsilon_1^{\frac{1}{r}}\mult (\varepsilon^*)^{\frac{1}{r^*}})=
 \mi{atoms}(\upsilon_1)\cup \mi{qatoms}(\upsilon_1)\cup \mi{atoms}(\varepsilon^*)\cup \mi{qatoms}(\varepsilon^*)\subseteq \mi{dom}({\mc V}_{\alpha-1})$,
$\mi{atoms}(\mi{reduced}^+((\upsilon_1^{\frac{1}{r}}\mult (\varepsilon^*)^{\frac{1}{r^*}})\gleq \varepsilon_2^{\frac{1}{r}}))\cup
 \mi{qatoms}(\mi{reduced}^+((\upsilon_1^{\frac{1}{r}}\mult (\varepsilon^*)^{\frac{1}{r^*}})\gleq \varepsilon_2^{\frac{1}{r}}))\underset{\text{(\ref{eq7b})}}{\subseteq}
 \mi{atoms}(\varepsilon_2^{\frac{1}{r}})\cup \mi{qatoms}(\varepsilon_2^{\frac{1}{r}})=\mi{atoms}(\varepsilon_2)\cup \mi{qatoms}(\varepsilon_2)\subseteq \mi{dom}({\mc V}_{\alpha-1})\subseteq \mi{dom}({\mc V}_\alpha)$;
by the induction hypothesis for $\alpha-1$, 
$\|\mi{reduced}^-((\upsilon_1^{\frac{1}{r}}\mult (\varepsilon^*)^{\frac{1}{r^*}})\gleq \varepsilon_2^{\frac{1}{r}})\|^{{\mc V}_{\alpha-1}}\underset{\text{(d)}}{\leq}
 \|\mi{reduced}^+((\upsilon_1^{\frac{1}{r}}\mult (\varepsilon^*)^{\frac{1}{r^*}})\gleq \varepsilon_2^{\frac{1}{r}})\|^{{\mc V}_{\alpha-1}}$;
\begin{alignat*}{1}
& \|\upsilon_1^{\frac{1}{r}}\mult (\varepsilon^*)^{\frac{1}{r^*}}\|^{{\mc V}_{\alpha-1}}=
  \left(\|\upsilon_1\|^{{\mc V}_{\alpha-1}}\right)^{\frac{1}{r}}\fswedge \left(\|\varepsilon^*\|^{{\mc V}_{\alpha-1}}\right)^{\frac{1}{r^*}}\underset{\text{(\ref{eq7iii})}}{\leq} 
  \|\varepsilon_2^{\frac{1}{r}}\|^{{\mc V}_{\alpha-1}}=\left(\|\varepsilon_2\|^{{\mc V}_{\alpha-1}}\right)^{\frac{1}{r}}, \\[1mm]
& \|\varepsilon_1\|^{{\mc V}_\alpha}=\|\upsilon_1\mult \delta(\alpha-1)^r\|^{{\mc V}_\alpha}=
  \|\upsilon_1\|^{{\mc V}_\alpha}\fswedge {\mc V}_\alpha(\delta(\alpha-1))^r\overset{\text{(b)}}{=\!\!=}
  \|\upsilon_1\|^{{\mc V}_{\alpha-1}}\fswedge \sigma_{\alpha-1}^r= \\
& \|\upsilon_1\|^{{\mc V}_{\alpha-1}}\fswedge \left(\|\varepsilon^*\|^{{\mc V}_{\alpha-1}}\right)^{\frac{r}{r^*}}\leq
  \|\varepsilon_2\|^{{\mc V}_{\alpha-1}}\overset{\text{(b)}}{=\!\!=} \|\varepsilon_2\|^{{\mc V}_\alpha};
\end{alignat*}
(d) holds.

Case 2.10.2.2.1.3:
$\diamond=\gle$.
Then $\varepsilon_1\diamond \varepsilon_2=(\upsilon_1\mult \delta(\alpha-1)^r)\gle \varepsilon_2\in \mi{clo}$;
there exist $\{l_0,\dots,l_n\}\subseteq \mbb{S}$ being guarded with respect to $\mbb{S}$,
$\langle l_0\rangle,\dots,\langle l_n\rangle\in \langle \mbb{S}\rangle$, $r_0,\dots,r_n\in \mbb{Q}^+$ satisfying
$(\upsilon_1\mult \delta(\alpha-1)^r)\gle \varepsilon_2=\mi{reduced}(\bigmult_{i=0}^n \langle l_i\rangle^{r_i})\in \mi{clo}\subseteq \mi{GLit}_{{\mc A}^\gu}^{{\mc L}\cup \tilde{\mbb{W}}^*}$;
$\mi{atoms}(\varepsilon_2)\cup \mi{qatoms}(\varepsilon_2)\subseteq 
 \mi{atoms}(\mi{reduced}(\bigmult_{i=0}^n \langle l_i\rangle^{r_i}))\cup \mi{qatoms}(\mi{reduced}(\bigmult_{i=0}^n \langle l_i\rangle^{r_i}))\underset{\text{(\ref{eq7g})}}{\subseteq}
 \mi{atoms}(\bigmult_{i=0}^n \langle l_i\rangle^{r_i})\cup \mi{qatoms}(\bigmult_{i=0}^n \langle l_i\rangle^{r_i})=
 \mi{atoms}(l_0,\dots,l_n)\cup \mi{qatoms}(l_0,\dots,l_n)$,
$\{\gz\gle a \,|\, a\in \mi{atoms}(\varepsilon_2)\cup \mi{qatoms}(\varepsilon_2)\}\subseteq 
 \{\gz\gle a \,|\, a\in \mi{atoms}(l_0,\dots,l_n)\cup \mi{qatoms}(l_0,\dots,l_n)\}\subseteq \mbb{S}$,
$\varepsilon_2\in \{\gu\}\cup \mi{GConj}_{{\mc A}^\gu}^{{\mc L}\cup \tilde{\mbb{W}}^*}$,
$\mi{atoms}(\varepsilon_2)\cup \mi{tcons}(\varepsilon_2)\cup \mi{qatoms}(\varepsilon_2)\subseteq {\mc A}^\gu=\mi{atoms}(\mbb{S})\cup \{\gu\}\cup (\mi{tcons}(\mbb{S})\cap \overline{C}_{\mc L})\cup \mi{qatoms}(\mbb{S})$;
for all $c\in \mi{tcons}(\varepsilon_2)\subseteq \{\gu\}\cup (\mi{tcons}(\mbb{S})\cap \overline{C}_{\mc L})\subseteq \mi{dom}({\mc V}_{\alpha-1})$,
either $c=\gu$, ${\mc V}_{\alpha-1}(c)={\mc V}_{\alpha-1}(\gu)=1$,
or $c\in \mi{tcons}(\mbb{S})\cap \overline{C}_{\mc L}$, ${\mc V}_{\alpha-1}(c)=\underline{c}\in C_{\mc L}\subseteq (0,1)$;
${\mc V}_{\alpha-1}(c)\in (0,1]$;
for all $a\in \mi{atoms}(\varepsilon_2)\cup \mi{qatoms}(\varepsilon_2)\subseteq \mi{dom}({\mc V}_{\alpha-1})$,
$\gz\gle a\in \mbb{S}$, 
$\gz\gle a\in \langle \mbb{S}\rangle$,
$\mi{dom}({\mc V}_{\alpha-1})=\mi{tcons}(\mbb{S})\cup \delta[\alpha-1]$,
$a\in \delta[\alpha-1]$;
by the induction hypothesis for $\alpha-1$, ${\mc V}_{\alpha-1}(a)\underset{\text{(g)}}{\in} (0,1]$;
$\|\varepsilon_2\|^{{\mc V}_{\alpha-1}}\in (0,1]$;
$((\upsilon_1\mult \delta(\alpha-1)^r)\gle \varepsilon_2)^{\frac{1}{r}}=(\upsilon_1^{\frac{1}{r}}\mult \delta(\alpha-1)^{\frac{r}{r}})\gle \varepsilon_2^{\frac{1}{r}}=
 (\upsilon_1^{\frac{1}{r}}\mult \delta(\alpha-1))\gle \varepsilon_2^{\frac{1}{r}}\underset{\text{(\ref{eq8d})}}{\in} \mi{clo}$,
$\delta(\alpha-1)^{r^*}\geql \varepsilon^*\in \mi{clo}$,
$\varepsilon^*\geql \delta(\alpha-1)^{r^*}\underset{\text{(\ref{eq8b})}}{\in} \mi{clo}$,
$(\varepsilon^*\geql \delta(\alpha-1)^{r^*})^{\frac{1}{r^*}}=(\varepsilon^*)^{\frac{1}{r^*}}\geql \delta(\alpha-1)^{\frac{r^*}{r^*}}=
 (\varepsilon^*)^{\frac{1}{r^*}}\geql \delta(\alpha-1)\underset{\text{(\ref{eq8d})}}{\in} \mi{clo}$,
\begin{alignat*}{1}
& \mi{reduced}(((\upsilon_1^{\frac{1}{r}}\mult \delta(\alpha-1))\gle \varepsilon_2^{\frac{1}{r}})\mult ((\varepsilon^*)^{\frac{1}{r^*}}\geql \delta(\alpha-1)))= \\
& \mi{reduced}((\upsilon_1^{\frac{1}{r}}\mult (\varepsilon^*)^{\frac{1}{r^*}}\mult \delta(\alpha-1))\gle (\varepsilon_2^{\frac{1}{r}}\mult \delta(\alpha-1)))\overset{\text{(\ref{eq7h})}}{=\!\!=} \\
& \mi{reduced}((\upsilon_1^{\frac{1}{r}}\mult (\varepsilon^*)^{\frac{1}{r^*}})\gle \varepsilon_2^{\frac{1}{r}})= \\
& \mi{reduced}^-((\upsilon_1^{\frac{1}{r}}\mult (\varepsilon^*)^{\frac{1}{r^*}})\gle \varepsilon_2^{\frac{1}{r}})\gle 
  \mi{reduced}^+((\upsilon_1^{\frac{1}{r}}\mult (\varepsilon^*)^{\frac{1}{r^*}})\gle \varepsilon_2^{\frac{1}{r}})\underset{\text{(\ref{eq8c})}}{\in} \mi{clo},
\end{alignat*}
$\mi{atoms}(\varepsilon^*)\cup \mi{qatoms}(\varepsilon^*), \mi{atoms}(\upsilon_1)\cup \mi{qatoms}(\upsilon_1)\subseteq \mi{dom}({\mc V}_{\alpha-1})\subseteq \mi{dom}({\mc V}_\alpha)$,
$\mi{atoms}(\mi{reduced}^-((\upsilon_1^{\frac{1}{r}}\mult (\varepsilon^*)^{\frac{1}{r^*}})\gle \varepsilon_2^{\frac{1}{r}}))\cup 
 \mi{qatoms}(\mi{reduced}^-((\upsilon_1^{\frac{1}{r}}\mult (\varepsilon^*)^{\frac{1}{r^*}})\gle \varepsilon_2^{\frac{1}{r}}))\underset{\text{(\ref{eq7a})}}{\subseteq}
 \mi{atoms}(\upsilon_1^{\frac{1}{r}}\mult (\varepsilon^*)^{\frac{1}{r^*}})\cup \mi{qatoms}(\upsilon_1^{\frac{1}{r}}\mult (\varepsilon^*)^{\frac{1}{r^*}})=
 \mi{atoms}(\upsilon_1)\cup \mi{qatoms}(\upsilon_1)\cup \mi{atoms}(\varepsilon^*)\cup \mi{qatoms}(\varepsilon^*)\subseteq \mi{dom}({\mc V}_{\alpha-1})$,
$\mi{atoms}(\mi{reduced}^+((\upsilon_1^{\frac{1}{r}}\mult (\varepsilon^*)^{\frac{1}{r^*}})\gle \varepsilon_2^{\frac{1}{r}}))\cup
 \mi{qatoms}(\mi{reduced}^+((\upsilon_1^{\frac{1}{r}}\mult (\varepsilon^*)^{\frac{1}{r^*}})\gle \varepsilon_2^{\frac{1}{r}}))\underset{\text{(\ref{eq7b})}}{\subseteq}
 \mi{atoms}(\varepsilon_2^{\frac{1}{r}})\cup \mi{qatoms}(\varepsilon_2^{\frac{1}{r}})=\mi{atoms}(\varepsilon_2)\cup \mi{qatoms}(\varepsilon_2)\subseteq \mi{dom}({\mc V}_{\alpha-1})\subseteq \mi{dom}({\mc V}_\alpha)$;
by the induction hypothesis for $\alpha-1$, 
$\|\mi{reduced}^-((\upsilon_1^{\frac{1}{r}}\mult (\varepsilon^*)^{\frac{1}{r^*}})\gle \varepsilon_2^{\frac{1}{r}})\|^{{\mc V}_{\alpha-1}}\underset{\text{(e)}}{<}
 \|\mi{reduced}^+((\upsilon_1^{\frac{1}{r}}\mult (\varepsilon^*)^{\frac{1}{r^*}})\gle \varepsilon_2^{\frac{1}{r}})\|^{{\mc V}_{\alpha-1}}$;
$\|\varepsilon_2^{\frac{1}{r}}\|^{{\mc V}_{\alpha-1}}=\left(\|\varepsilon_2\|^{{\mc V}_{\alpha-1}}\right)^{\frac{1}{r}}\in (0,1]$,
\begin{alignat*}{1}
& \|\upsilon_1^{\frac{1}{r}}\mult (\varepsilon^*)^{\frac{1}{r^*}}\|^{{\mc V}_{\alpha-1}}=
  \left(\|\upsilon_1\|^{{\mc V}_{\alpha-1}}\right)^{\frac{1}{r}}\fswedge \left(\|\varepsilon^*\|^{{\mc V}_{\alpha-1}}\right)^{\frac{1}{r^*}}\underset{\text{(\ref{eq7iiii})}}{<} 
  \|\varepsilon_2^{\frac{1}{r}}\|^{{\mc V}_{\alpha-1}}=\left(\|\varepsilon_2\|^{{\mc V}_{\alpha-1}}\right)^{\frac{1}{r}}, \\[1mm]
& \|\varepsilon_1\|^{{\mc V}_\alpha}=\|\upsilon_1\mult \delta(\alpha-1)^r\|^{{\mc V}_\alpha}=
  \|\upsilon_1\|^{{\mc V}_\alpha}\fswedge {\mc V}_\alpha(\delta(\alpha-1))^r\overset{\text{(b)}}{=\!\!=}
  \|\upsilon_1\|^{{\mc V}_{\alpha-1}}\fswedge \sigma_{\alpha-1}^r= \\
& \|\upsilon_1\|^{{\mc V}_{\alpha-1}}\fswedge \left(\|\varepsilon^*\|^{{\mc V}_{\alpha-1}}\right)^{\frac{r}{r^*}}<
  \|\varepsilon_2\|^{{\mc V}_{\alpha-1}}\overset{\text{(b)}}{=\!\!=} \|\varepsilon_2\|^{{\mc V}_\alpha};
\end{alignat*}
(e) holds.

Case 2.10.2.2.2:
$\delta(\alpha-1)\not\in \mi{atoms}(\varepsilon_1)\cup \mi{qatoms}(\varepsilon_1)$ and $\delta(\alpha-1)\in \mi{atoms}(\varepsilon_2)\cup \mi{qatoms}(\varepsilon_2)$.
Then $\delta(\alpha-1)\not\in \mi{dom}({\mc V}_{\alpha-1})$,
$\delta(\alpha-1)\not\in \mi{atoms}(\varepsilon_1)\cup \mi{qatoms}(\varepsilon_1)\subseteq \mi{dom}({\mc V}_{\alpha-1})\cup \{\delta(\alpha-1)\}$,
$\mi{atoms}(\varepsilon_1)\cup \mi{qatoms}(\varepsilon_1)=(\mi{atoms}(\varepsilon_1)\cup \mi{qatoms}(\varepsilon_1))-\{\delta(\alpha-1)\}\subseteq
                                                          (\mi{dom}({\mc V}_{\alpha-1})\cup \{\delta(\alpha-1)\})-\{\delta(\alpha-1)\}=
                                                          (\mi{dom}({\mc V}_{\alpha-1})-\{\delta(\alpha-1)\})\cup (\{\delta(\alpha-1)\}-\{\delta(\alpha-1)\})=
                                                          \mi{dom}({\mc V}_{\alpha-1})$,
$\varepsilon_2=\upsilon_2\mult \delta(\alpha-1)^r\in \mi{GConj}_{{\mc A}^\gu}^{{\mc L}\cup \tilde{\mbb{W}}^*}$, $\upsilon_2\in \{\gu\}\cup \mi{GConj}_{{\mc A}^\gu}^{{\mc L}\cup \tilde{\mbb{W}}^*}$, $r\in \mbb{Q}^+$,
$\delta(\alpha-1)\not\in \mi{atoms}(\upsilon_2)\cup \mi{qatoms}(\upsilon_2)\subseteq \mi{atoms}(\varepsilon_2)\cup \mi{qatoms}(\varepsilon_2)\subseteq \mi{dom}({\mc V}_{\alpha-1})\cup \{\delta(\alpha-1)\}$,
$\mi{atoms}(\upsilon_2)\cup \mi{qatoms}(\upsilon_2)=(\mi{atoms}(\upsilon_2)\cup \mi{qatoms}(\upsilon_2))-\{\delta(\alpha-1)\}\subseteq 
                                                    (\mi{dom}({\mc V}_{\alpha-1})\cup \{\delta(\alpha-1)\})-\{\delta(\alpha-1)\}=
                                                    \mi{dom}({\mc V}_{\alpha-1})$.
We get three cases for $\diamond\in \{\geql,\gleq,\gle\}$.

Case 2.10.2.2.2.1:
$\diamond=\geql$.
Then $\varepsilon_1\diamond \varepsilon_2=\varepsilon_1\geql (\upsilon_2\mult \delta(\alpha-1)^r)\in \mi{clo}$,
$(\varepsilon_1\geql (\upsilon_2\mult \delta(\alpha-1)^r))^{\frac{1}{r}}=\varepsilon_1^{\frac{1}{r}}\geql (\upsilon_2^{\frac{1}{r}}\mult \delta(\alpha-1)^{\frac{r}{r}})=
 \varepsilon_1^{\frac{1}{r}}\geql (\upsilon_2^{\frac{1}{r}}\mult \delta(\alpha-1))\underset{\text{(\ref{eq8d})}}{\in} \mi{clo}$,
$\delta(\alpha-1)^{r^*}\geql \varepsilon^*\in \mi{clo}$,
$(\delta(\alpha-1)^{r^*}\geql \varepsilon^*)^{\frac{1}{r^*}}=\delta(\alpha-1)^{\frac{r^*}{r^*}}\geql (\varepsilon^*)^{\frac{1}{r^*}}=
 \delta(\alpha-1)\geql (\varepsilon^*)^{\frac{1}{r^*}}\underset{\text{(\ref{eq8d})}}{\in} \mi{clo}$,
\begin{alignat*}{1}
& \mi{reduced}((\varepsilon_1^{\frac{1}{r}}\geql (\upsilon_2^{\frac{1}{r}}\mult \delta(\alpha-1)))\mult (\delta(\alpha-1)\geql (\varepsilon^*)^{\frac{1}{r^*}}))= \\
& \mi{reduced}((\varepsilon_1^{\frac{1}{r}}\mult \delta(\alpha-1))\geql (\upsilon_2^{\frac{1}{r}}\mult (\varepsilon^*)^{\frac{1}{r^*}}\mult \delta(\alpha-1)))\overset{\text{(\ref{eq7h})}}{=\!\!=} \\
& \mi{reduced}(\varepsilon_1^{\frac{1}{r}}\geql (\upsilon_2^{\frac{1}{r}}\mult (\varepsilon^*)^{\frac{1}{r^*}}))= \\
& \mi{reduced}^-(\varepsilon_1^{\frac{1}{r}}\geql (\upsilon_2^{\frac{1}{r}}\mult (\varepsilon^*)^{\frac{1}{r^*}}))\geql 
  \mi{reduced}^+(\varepsilon_1^{\frac{1}{r}}\geql (\upsilon_2^{\frac{1}{r}}\mult (\varepsilon^*)^{\frac{1}{r^*}}))\underset{\text{(\ref{eq8c})}}{\in} \mi{clo},
\end{alignat*}
$\mi{atoms}(\varepsilon^*)\cup \mi{qatoms}(\varepsilon^*), \mi{atoms}(\upsilon_2)\cup \mi{qatoms}(\upsilon_2)\subseteq \mi{dom}({\mc V}_{\alpha-1})\subseteq \mi{dom}({\mc V}_\alpha)$,
$\mi{atoms}(\mi{reduced}^-(\varepsilon_1^{\frac{1}{r}}\geql (\upsilon_2^{\frac{1}{r}}\mult (\varepsilon^*)^{\frac{1}{r^*}})))\cup 
 \mi{qatoms}(\mi{reduced}^-(\varepsilon_1^{\frac{1}{r}}\geql (\upsilon_2^{\frac{1}{r}}\mult (\varepsilon^*)^{\frac{1}{r^*}})))\underset{\text{(\ref{eq7a})}}{\subseteq}
 \mi{atoms}(\varepsilon_1^{\frac{1}{r}})\cup \mi{qatoms}(\varepsilon_1^{\frac{1}{r}})=\mi{atoms}(\varepsilon_1)\cup \mi{qatoms}(\varepsilon_1)\subseteq \mi{dom}({\mc V}_{\alpha-1})\subseteq \mi{dom}({\mc V}_\alpha)$,
$\mi{atoms}(\mi{reduced}^+(\varepsilon_1^{\frac{1}{r}}\geql (\upsilon_2^{\frac{1}{r}}\mult (\varepsilon^*)^{\frac{1}{r^*}})))\cup
 \mi{qatoms}(\mi{reduced}^+((\varepsilon_1^{\frac{1}{r}}\geql (\upsilon_2^{\frac{1}{r}}\mult (\varepsilon^*)^{\frac{1}{r^*}})))\underset{\text{(\ref{eq7b})}}{\subseteq}
 \mi{atoms}(\upsilon_2^{\frac{1}{r}}\mult (\varepsilon^*)^{\frac{1}{r^*}})\cup \mi{qatoms}(\upsilon_2^{\frac{1}{r}}\mult (\varepsilon^*)^{\frac{1}{r^*}})=
 \mi{atoms}(\upsilon_2)\cup \mi{qatoms}(\upsilon_2)\cup \mi{atoms}(\varepsilon^*)\cup \mi{qatoms}(\varepsilon^*)\subseteq \mi{dom}({\mc V}_{\alpha-1})$;
by the induction hypothesis for $\alpha-1$, 
$\|\mi{reduced}^-(\varepsilon_1^{\frac{1}{r}}\geql (\upsilon_2^{\frac{1}{r}}\mult (\varepsilon^*)^{\frac{1}{r^*}}))\|^{{\mc V}_{\alpha-1}}\overset{\text{(c)}}{=\!\!=}
 \|\mi{reduced}^+(\varepsilon_1^{\frac{1}{r}}\geql (\upsilon_2^{\frac{1}{r}}\mult (\varepsilon^*)^{\frac{1}{r^*}}))\|^{{\mc V}_{\alpha-1}}$;
\begin{alignat*}{1}
& \|\varepsilon_1^{\frac{1}{r}}\|^{{\mc V}_{\alpha-1}}=\left(\|\varepsilon_1\|^{{\mc V}_{\alpha-1}}\right)^{\frac{1}{r}}\overset{\text{(\ref{eq7ii})}}{=\!\!=}
  \|\upsilon_2^{\frac{1}{r}}\mult (\varepsilon^*)^{\frac{1}{r^*}}\|^{{\mc V}_{\alpha-1}}=
  \left(\|\upsilon_2\|^{{\mc V}_{\alpha-1}}\right)^{\frac{1}{r}}\fswedge \left(\|\varepsilon^*\|^{{\mc V}_{\alpha-1}}\right)^{\frac{1}{r^*}}, \\[1mm]
& \|\varepsilon_1\|^{{\mc V}_\alpha}\overset{\text{(b)}}{=\!\!=} \|\varepsilon_1\|^{{\mc V}_{\alpha-1}}= 
  \|\varepsilon_2\|^{{\mc V}_\alpha}=\|\upsilon_2\mult \delta(\alpha-1)^r\|^{{\mc V}_\alpha}= \\
& \|\upsilon_2\|^{{\mc V}_\alpha}\fswedge {\mc V}_\alpha(\delta(\alpha-1))^r\overset{\text{(b)}}{=\!\!=}
  \|\upsilon_2\|^{{\mc V}_{\alpha-1}}\fswedge \sigma_{\alpha-1}^r= 
  \|\upsilon_2\|^{{\mc V}_{\alpha-1}}\fswedge \left(\|\varepsilon^*\|^{{\mc V}_{\alpha-1}}\right)^{\frac{r}{r^*}};
\end{alignat*}
(c) holds.

Case 2.10.2.2.2.2:
$\diamond=\gleq$.
Then $\varepsilon_1\diamond \varepsilon_2=\varepsilon_1\gleq (\upsilon_2\mult \delta(\alpha-1)^r)\in \mi{clo}$,
$(\varepsilon_1\gleq (\upsilon_2\mult \delta(\alpha-1)^r))^{\frac{1}{r}}=\varepsilon_1^{\frac{1}{r}}\gleq (\upsilon_2^{\frac{1}{r}}\mult \delta(\alpha-1)^{\frac{r}{r}})=
 \varepsilon_1^{\frac{1}{r}}\gleq (\upsilon_2^{\frac{1}{r}}\mult \delta(\alpha-1))\underset{\text{(\ref{eq8d})}}{\in} \mi{clo}$,
$\delta(\alpha-1)^{r^*}\geql \varepsilon^*\in \mi{clo}$,
$(\delta(\alpha-1)^{r^*}\geql \varepsilon^*)^{\frac{1}{r^*}}=\delta(\alpha-1)^{\frac{r^*}{r^*}}\geql (\varepsilon^*)^{\frac{1}{r^*}}=
 \delta(\alpha-1)\geql (\varepsilon^*)^{\frac{1}{r^*}}\underset{\text{(\ref{eq8d})}}{\in} \mi{clo}$,
\begin{alignat*}{1}
& \mi{reduced}((\varepsilon_1^{\frac{1}{r}}\gleq (\upsilon_2^{\frac{1}{r}}\mult \delta(\alpha-1)))\mult (\delta(\alpha-1)\geql (\varepsilon^*)^{\frac{1}{r^*}}))= \\
& \mi{reduced}((\varepsilon_1^{\frac{1}{r}}\mult \delta(\alpha-1))\gleq (\upsilon_2^{\frac{1}{r}}\mult (\varepsilon^*)^{\frac{1}{r^*}}\mult \delta(\alpha-1)))\overset{\text{(\ref{eq7h})}}{=\!\!=} \\
& \mi{reduced}(\varepsilon_1^{\frac{1}{r}}\gleq (\upsilon_2^{\frac{1}{r}}\mult (\varepsilon^*)^{\frac{1}{r^*}}))= \\
& \mi{reduced}^-(\varepsilon_1^{\frac{1}{r}}\gleq (\upsilon_2^{\frac{1}{r}}\mult (\varepsilon^*)^{\frac{1}{r^*}}))\gleq 
  \mi{reduced}^+(\varepsilon_1^{\frac{1}{r}}\gleq (\upsilon_2^{\frac{1}{r}}\mult (\varepsilon^*)^{\frac{1}{r^*}}))\underset{\text{(\ref{eq8c})}}{\in} \mi{clo},
\end{alignat*}
$\mi{atoms}(\varepsilon^*)\cup \mi{qatoms}(\varepsilon^*), \mi{atoms}(\upsilon_2)\cup \mi{qatoms}(\upsilon_2)\subseteq \mi{dom}({\mc V}_{\alpha-1})\subseteq \mi{dom}({\mc V}_\alpha)$,
$\mi{atoms}(\mi{reduced}^-(\varepsilon_1^{\frac{1}{r}}\gleq (\upsilon_2^{\frac{1}{r}}\mult (\varepsilon^*)^{\frac{1}{r^*}})))\cup 
 \mi{qatoms}(\mi{reduced}^-(\varepsilon_1^{\frac{1}{r}}\gleq (\upsilon_2^{\frac{1}{r}}\mult (\varepsilon^*)^{\frac{1}{r^*}})))\underset{\text{(\ref{eq7a})}}{\subseteq}
 \mi{atoms}(\varepsilon_1^{\frac{1}{r}})\cup \mi{qatoms}(\varepsilon_1^{\frac{1}{r}})=\mi{atoms}(\varepsilon_1)\cup \mi{qatoms}(\varepsilon_1)\subseteq \mi{dom}({\mc V}_{\alpha-1})\subseteq \mi{dom}({\mc V}_\alpha)$,
$\mi{atoms}(\mi{reduced}^+(\varepsilon_1^{\frac{1}{r}}\gleq (\upsilon_2^{\frac{1}{r}}\mult (\varepsilon^*)^{\frac{1}{r^*}})))\cup
 \mi{qatoms}(\mi{reduced}^+((\varepsilon_1^{\frac{1}{r}}\gleq (\upsilon_2^{\frac{1}{r}}\mult (\varepsilon^*)^{\frac{1}{r^*}})))\underset{\text{(\ref{eq7b})}}{\subseteq}
 \mi{atoms}(\upsilon_2^{\frac{1}{r}}\mult (\varepsilon^*)^{\frac{1}{r^*}})\cup \mi{qatoms}(\upsilon_2^{\frac{1}{r}}\mult (\varepsilon^*)^{\frac{1}{r^*}})=
 \mi{atoms}(\upsilon_2)\cup \mi{qatoms}(\upsilon_2)\cup \mi{atoms}(\varepsilon^*)\cup \mi{qatoms}(\varepsilon^*)\subseteq \mi{dom}({\mc V}_{\alpha-1})$;
by the induction hypothesis for $\alpha-1$, 
$\|\mi{reduced}^-(\varepsilon_1^{\frac{1}{r}}\gleq (\upsilon_2^{\frac{1}{r}}\mult (\varepsilon^*)^{\frac{1}{r^*}}))\|^{{\mc V}_{\alpha-1}}\underset{\text{(d)}}{\leq}
 \|\mi{reduced}^+(\varepsilon_1^{\frac{1}{r}}\gleq (\upsilon_2^{\frac{1}{r}}\mult (\varepsilon^*)^{\frac{1}{r^*}}))\|^{{\mc V}_{\alpha-1}}$;
\begin{alignat*}{1}
& \|\varepsilon_1^{\frac{1}{r}}\|^{{\mc V}_{\alpha-1}}=\left(\|\varepsilon_1\|^{{\mc V}_{\alpha-1}}\right)^{\frac{1}{r}}\underset{\text{(\ref{eq7iii})}}{\leq}
  \|\upsilon_2^{\frac{1}{r}}\mult (\varepsilon^*)^{\frac{1}{r^*}}\|^{{\mc V}_{\alpha-1}}=
  \left(\|\upsilon_2\|^{{\mc V}_{\alpha-1}}\right)^{\frac{1}{r}}\fswedge \left(\|\varepsilon^*\|^{{\mc V}_{\alpha-1}}\right)^{\frac{1}{r^*}}, \\[1mm]
& \|\varepsilon_1\|^{{\mc V}_\alpha}\overset{\text{(b)}}{=\!\!=} \|\varepsilon_1\|^{{\mc V}_{\alpha-1}}\leq 
  \|\varepsilon_2\|^{{\mc V}_\alpha}=\|\upsilon_2\mult \delta(\alpha-1)^r\|^{{\mc V}_\alpha}= \\
& \|\upsilon_2\|^{{\mc V}_\alpha}\fswedge {\mc V}_\alpha(\delta(\alpha-1))^r\overset{\text{(b)}}{=\!\!=}
  \|\upsilon_2\|^{{\mc V}_{\alpha-1}}\fswedge \sigma_{\alpha-1}^r= 
  \|\upsilon_2\|^{{\mc V}_{\alpha-1}}\fswedge \left(\|\varepsilon^*\|^{{\mc V}_{\alpha-1}}\right)^{\frac{r}{r^*}};
\end{alignat*}
(d) holds.

Case 2.10.2.2.2.3:
$\diamond=\gle$.
Then $\varepsilon_1\diamond \varepsilon_2=\varepsilon_1\gle (\upsilon_2\mult \delta(\alpha-1)^r)\in \mi{clo}$;
there exist $\{l_0,\dots,l_n\}\subseteq \mbb{S}$ being guarded with respect to $\mbb{S}$,
$\langle l_0\rangle,\dots,\langle l_n\rangle\in \langle \mbb{S}\rangle$, $r_0,\dots,r_n\in \mbb{Q}^+$ satisfying
$\varepsilon_1\gle (\upsilon_2\mult \delta(\alpha-1)^r)=\mi{reduced}(\bigmult_{i=0}^n \langle l_i\rangle^{r_i})\in \mi{clo}\subseteq \mi{GLit}_{{\mc A}^\gu}^{{\mc L}\cup \tilde{\mbb{W}}^*}$;
$\mi{atoms}(\varepsilon_1)\cup \mi{qatoms}(\varepsilon_1)\subseteq 
 \mi{atoms}(\mi{reduced}(\bigmult_{i=0}^n \langle l_i\rangle^{r_i}))\cup \mi{qatoms}(\mi{reduced}(\bigmult_{i=0}^n \langle l_i\rangle^{r_i}))\underset{\text{(\ref{eq7g})}}{\subseteq}
 \mi{atoms}(\bigmult_{i=0}^n \langle l_i\rangle^{r_i})\cup \mi{qatoms}(\bigmult_{i=0}^n \langle l_i\rangle^{r_i})=
 \mi{atoms}(l_0,\dots,l_n)\cup \mi{qatoms}(l_0,\dots,l_n)$,
$\{\gz\gle a \,|\, a\in \mi{atoms}(\varepsilon_1)\cup \mi{qatoms}(\varepsilon_1)\}\subseteq 
 \{\gz\gle a \,|\, a\in \mi{atoms}(l_0,\dots,l_n)\cup \mi{qatoms}(l_0,\dots,l_n)\}\subseteq \mbb{S}$,
$\varepsilon_1\in \{\gu\}\cup \mi{GConj}_{{\mc A}^\gu}^{{\mc L}\cup \tilde{\mbb{W}}^*}$,
$\mi{atoms}(\varepsilon_1)\cup \mi{tcons}(\varepsilon_1)\cup \mi{qatoms}(\varepsilon_1)\subseteq {\mc A}^\gu=\mi{atoms}(\mbb{S})\cup \{\gu\}\cup (\mi{tcons}(\mbb{S})\cap \overline{C}_{\mc L})\cup \mi{qatoms}(\mbb{S})$;
for all $c\in \mi{tcons}(\varepsilon_1)\subseteq \{\gu\}\cup (\mi{tcons}(\mbb{S})\cap \overline{C}_{\mc L})\subseteq \mi{dom}({\mc V}_{\alpha-1})$,
either $c=\gu$, ${\mc V}_{\alpha-1}(c)={\mc V}_{\alpha-1}(\gu)=1$,
or $c\in \mi{tcons}(\mbb{S})\cap \overline{C}_{\mc L}$, ${\mc V}_{\alpha-1}(c)=\underline{c}\in C_{\mc L}\subseteq (0,1)$;
${\mc V}_{\alpha-1}(c)\in (0,1]$;
for all $a\in \mi{atoms}(\varepsilon_1)\cup \mi{qatoms}(\varepsilon_1)\subseteq \mi{dom}({\mc V}_{\alpha-1})$,
$\gz\gle a\in \mbb{S}$, 
$\gz\gle a\in \langle \mbb{S}\rangle$,
$\mi{dom}({\mc V}_{\alpha-1})=\mi{tcons}(\mbb{S})\cup \delta[\alpha-1]$,
$a\in \delta[\alpha-1]$;
by the induction hypothesis for $\alpha-1$, ${\mc V}_{\alpha-1}(a)\underset{\text{(g)}}{\in} (0,1]$;
$\|\varepsilon_1\|^{{\mc V}_{\alpha-1}}\in (0,1]$;
$(\varepsilon_1\gle (\upsilon_2\mult \delta(\alpha-1)^r))^{\frac{1}{r}}=\varepsilon_1^{\frac{1}{r}}\gle (\upsilon_2^{\frac{1}{r}}\mult \delta(\alpha-1)^{\frac{r}{r}})=
 \varepsilon_1^{\frac{1}{r}}\gle (\upsilon_2^{\frac{1}{r}}\mult \delta(\alpha-1))\underset{\text{(\ref{eq8d})}}{\in} \mi{clo}$,
$\delta(\alpha-1)^{r^*}\geql \varepsilon^*\in \mi{clo}$,
$(\delta(\alpha-1)^{r^*}\geql \varepsilon^*)^{\frac{1}{r^*}}=\delta(\alpha-1)^{\frac{r^*}{r^*}}\geql (\varepsilon^*)^{\frac{1}{r^*}}=
 \delta(\alpha-1)\geql (\varepsilon^*)^{\frac{1}{r^*}}\underset{\text{(\ref{eq8d})}}{\in} \mi{clo}$,
\begin{alignat*}{1}
& \mi{reduced}((\varepsilon_1^{\frac{1}{r}}\gle (\upsilon_2^{\frac{1}{r}}\mult \delta(\alpha-1)))\mult (\delta(\alpha-1)\geql (\varepsilon^*)^{\frac{1}{r^*}}))= \\
& \mi{reduced}((\varepsilon_1^{\frac{1}{r}}\mult \delta(\alpha-1))\gle (\upsilon_2^{\frac{1}{r}}\mult (\varepsilon^*)^{\frac{1}{r^*}}\mult \delta(\alpha-1)))\overset{\text{(\ref{eq7h})}}{=\!\!=} \\
& \mi{reduced}(\varepsilon_1^{\frac{1}{r}}\gle (\upsilon_2^{\frac{1}{r}}\mult (\varepsilon^*)^{\frac{1}{r^*}}))= \\
& \mi{reduced}^-(\varepsilon_1^{\frac{1}{r}}\gle (\upsilon_2^{\frac{1}{r}}\mult (\varepsilon^*)^{\frac{1}{r^*}}))\gle 
  \mi{reduced}^+(\varepsilon_1^{\frac{1}{r}}\gle (\upsilon_2^{\frac{1}{r}}\mult (\varepsilon^*)^{\frac{1}{r^*}}))\underset{\text{(\ref{eq8c})}}{\in} \mi{clo},
\end{alignat*}
$\mi{atoms}(\varepsilon^*)\cup \mi{qatoms}(\varepsilon^*), \mi{atoms}(\upsilon_2)\cup \mi{qatoms}(\upsilon_2)\subseteq \mi{dom}({\mc V}_{\alpha-1})\subseteq \mi{dom}({\mc V}_\alpha)$,
$\mi{atoms}(\mi{reduced}^-(\varepsilon_1^{\frac{1}{r}}\gle (\upsilon_2^{\frac{1}{r}}\mult (\varepsilon^*)^{\frac{1}{r^*}})))\cup 
 \mi{qatoms}(\mi{reduced}^-(\varepsilon_1^{\frac{1}{r}}\gle (\upsilon_2^{\frac{1}{r}}\mult (\varepsilon^*)^{\frac{1}{r^*}})))\underset{\text{(\ref{eq7a})}}{\subseteq}
 \mi{atoms}(\varepsilon_1^{\frac{1}{r}})\cup \mi{qatoms}(\varepsilon_1^{\frac{1}{r}})=\mi{atoms}(\varepsilon_1)\cup \mi{qatoms}(\varepsilon_1)\subseteq \mi{dom}({\mc V}_{\alpha-1})\subseteq \mi{dom}({\mc V}_\alpha)$,
$\mi{atoms}(\mi{reduced}^+(\varepsilon_1^{\frac{1}{r}}\gle (\upsilon_2^{\frac{1}{r}}\mult (\varepsilon^*)^{\frac{1}{r^*}})))\cup
 \mi{qatoms}(\mi{reduced}^+((\varepsilon_1^{\frac{1}{r}}\gle (\upsilon_2^{\frac{1}{r}}\mult (\varepsilon^*)^{\frac{1}{r^*}})))\underset{\text{(\ref{eq7b})}}{\subseteq}
 \mi{atoms}(\upsilon_2^{\frac{1}{r}}\mult (\varepsilon^*)^{\frac{1}{r^*}})\cup \mi{qatoms}(\upsilon_2^{\frac{1}{r}}\mult (\varepsilon^*)^{\frac{1}{r^*}})=
 \mi{atoms}(\upsilon_2)\cup \mi{qatoms}(\upsilon_2)\cup \mi{atoms}(\varepsilon^*)\cup \mi{qatoms}(\varepsilon^*)\subseteq \mi{dom}({\mc V}_{\alpha-1})$;
by the induction hypothesis for $\alpha-1$, 
$\|\mi{reduced}^-(\varepsilon_1^{\frac{1}{r}}\gle (\upsilon_2^{\frac{1}{r}}\mult (\varepsilon^*)^{\frac{1}{r^*}}))\|^{{\mc V}_{\alpha-1}}\underset{\text{(e)}}{<}
 \|\mi{reduced}^+(\varepsilon_1^{\frac{1}{r}}\gle (\upsilon_2^{\frac{1}{r}}\mult (\varepsilon^*)^{\frac{1}{r^*}}))\|^{{\mc V}_{\alpha-1}}$;
$\|\varepsilon_1^{\frac{1}{r}}\|^{{\mc V}_{\alpha-1}}=\left(\|\varepsilon_1\|^{{\mc V}_{\alpha-1}}\right)^{\frac{1}{r}}\in (0,1]$,
\begin{alignat*}{1}
& \|\varepsilon_1^{\frac{1}{r}}\|^{{\mc V}_{\alpha-1}}=\left(\|\varepsilon_1\|^{{\mc V}_{\alpha-1}}\right)^{\frac{1}{r}}\underset{\text{(\ref{eq7iiii})}}{<}
  \|\upsilon_2^{\frac{1}{r}}\mult (\varepsilon^*)^{\frac{1}{r^*}}\|^{{\mc V}_{\alpha-1}}=
  \left(\|\upsilon_2\|^{{\mc V}_{\alpha-1}}\right)^{\frac{1}{r}}\fswedge \left(\|\varepsilon^*\|^{{\mc V}_{\alpha-1}}\right)^{\frac{1}{r^*}}, \\[1mm]
& \|\varepsilon_1\|^{{\mc V}_\alpha}\overset{\text{(b)}}{=\!\!=} \|\varepsilon_1\|^{{\mc V}_{\alpha-1}}<
  \|\varepsilon_2\|^{{\mc V}_\alpha}=\|\upsilon_2\mult \delta(\alpha-1)^r\|^{{\mc V}_\alpha}= \\
& \|\upsilon_2\|^{{\mc V}_\alpha}\fswedge {\mc V}_\alpha(\delta(\alpha-1))^r\overset{\text{(b)}}{=\!\!=}
  \|\upsilon_2\|^{{\mc V}_{\alpha-1}}\fswedge \sigma_{\alpha-1}^r= 
  \|\upsilon_2\|^{{\mc V}_{\alpha-1}}\fswedge \left(\|\varepsilon^*\|^{{\mc V}_{\alpha-1}}\right)^{\frac{r}{r^*}};
\end{alignat*}
(e) holds.

So, in all Cases 2.9, 2.10.1, and 2.10.2, (c--e) hold.

Let $a\in \delta[\alpha]=\delta[\alpha-1]\cup \{\delta(\alpha-1)\}\subseteq \mi{dom}({\mc V}_\alpha)$ and $a\geql \gz\in \langle \mbb{S}\rangle$.
Then $\delta(\alpha-1)\not\in \delta[\alpha-1]$.
We get two cases for $a$.

Case 2.11:
$a\in \delta[\alpha-1]\subseteq \mi{dom}({\mc V}_{\alpha-1})\subseteq \mi{dom}({\mc V}_\alpha)$ and $a\geql \gz\in \langle \mbb{S}\rangle$.
Then, by the induction hypothesis for $\alpha-1$, ${\mc V}_\alpha(a)\overset{\text{(b)}}{=\!\!=} {\mc V}_{\alpha-1}(a)\overset{\text{(f)}}{=\!\!=} 0$;
(f) holds.

Case 2.12:
$a=\delta(\alpha-1)$.
Then $a\geql \gz=\delta(\alpha-1)\geql \gz\in \langle \mbb{S}\rangle$,
${\mc V}_{\alpha-1}(\gz)=0\in \mbb{E}_{\alpha-1}$;
by (\ref{eq8g}a), $\mbb{E}_{\alpha-1}=\{0\}$ is a singleton;
${\mc V}_\alpha(a)={\mc V}_\alpha(\delta(\alpha-1))=\sigma_{\alpha-1}=\bigfvee \mbb{E}_{\alpha-1}=\bigfvee \{0\}=0$;
(f) holds.

So, in both Cases 2.11 and 2.12, (f) holds.

Let $a\in \delta[\alpha]=\delta[\alpha-1]\cup \{\delta(\alpha-1)\}\subseteq \mi{dom}({\mc V}_\alpha)$ and $\gz\gle a\in \langle \mbb{S}\rangle$.
Then $\delta(\alpha-1)\not\in \delta[\alpha-1]$.
We get two cases for $a$.

Case 2.13:
$a\in \delta[\alpha-1]\subseteq \mi{dom}({\mc V}_{\alpha-1})\subseteq \mi{dom}({\mc V}_\alpha)$ and $\gz\gle a\in \langle \mbb{S}\rangle$.
Then, by the induction hypothesis for $\alpha-1$, ${\mc V}_\alpha(a)\overset{\text{(b)}}{=\!\!=} {\mc V}_{\alpha-1}(a)\underset{\text{(g)}}{\in} (0,1]$;
(g) holds.

Case 2.14:
$a=\delta(\alpha-1)$.
Then $\gz\gle a=\gz\gle \delta(\alpha-1)\in \langle \mbb{S}\rangle$.
We get two cases for $\mbb{E}_{\alpha-1}$.

Case 2.14.1:
$\mbb{E}_{\alpha-1}=\emptyset$.
Then $\gz\gle \delta(\alpha-1)\in \langle \mbb{S}\rangle$;
by (\ref{eq8j}b), $0\leq \bigfvee \mbb{DE}_{\alpha-1}\leq \sigma_{\alpha-1}\leq \bigfwedge \mbb{UE}_{\alpha-1}\leq 1$;
by (\ref{eq8j}c), $0\leq \bigfvee \mbb{D}_{\alpha-1}\leq \sigma_{\alpha-1}\leq \bigfwedge \mbb{U}_{\alpha-1}\leq 1$;
\begin{alignat*}{1}
& 0\leq \bigfvee \mbb{D}_{\alpha-1}\leq \mi{max}(\bigfvee \mbb{DE}_{\alpha-1},\bigfvee \mbb{D}_{\alpha-1})\leq \\
& \sigma_{\alpha-1}=\frac{\mi{max}(\bigfvee \mbb{DE}_{\alpha-1},\bigfvee \mbb{D}_{\alpha-1})+\mi{min}(\bigfwedge \mbb{UE}_{\alpha-1},\bigfwedge \mbb{U}_{\alpha-1})}{2}\leq \\
& \mi{min}(\bigfwedge \mbb{UE}_{\alpha-1},\bigfwedge \mbb{U}_{\alpha-1})\leq 1.                     
\end{alignat*}
We get two cases for $\bigfvee \mbb{D}_{\alpha-1}$, $\mi{max}(\bigfvee \mbb{DE}_{\alpha-1},\bigfvee \mbb{D}_{\alpha-1})$, and $\mi{min}(\bigfwedge \mbb{UE}_{\alpha-1},\bigfwedge \mbb{U}_{\alpha-1})$.

Case 2.14.1.1:
Either $\bigfvee \mbb{D}_{\alpha-1}<\mi{max}(\bigfvee \mbb{DE}_{\alpha-1},\bigfvee \mbb{D}_{\alpha-1})$
or $\mi{max}(\bigfvee \mbb{DE}_{\alpha-1},\bigfvee \mbb{D}_{\alpha-1})<\mi{min}(\bigfwedge \mbb{UE}_{\alpha-1},\bigfwedge \mbb{U}_{\alpha-1})$.
Then, 
\begin{alignat*}{1}
& \text{either}\ 0\leq \bigfvee \mbb{D}_{\alpha-1}<\mi{max}(\bigfvee \mbb{DE}_{\alpha-1},\bigfvee \mbb{D}_{\alpha-1})\leq \\
& {\mc V}_\alpha(\delta(\alpha-1))=\sigma_{\alpha-1}=\frac{\mi{max}(\bigfvee \mbb{DE}_{\alpha-1},\bigfvee \mbb{D}_{\alpha-1})+\mi{min}(\bigfwedge \mbb{UE}_{\alpha-1},\bigfwedge \mbb{U}_{\alpha-1})}{2}\leq \\
& \mi{min}(\bigfwedge \mbb{UE}_{\alpha-1},\bigfwedge \mbb{U}_{\alpha-1})\leq 1 \\[1mm]
& \text{or}\ 0\leq \mi{max}(\bigfvee \mbb{DE}_{\alpha-1},\bigfvee \mbb{D}_{\alpha-1})< \\
& {\mc V}_\alpha(\delta(\alpha-1))=\sigma_{\alpha-1}=\frac{\mi{max}(\bigfvee \mbb{DE}_{\alpha-1},\bigfvee \mbb{D}_{\alpha-1})+\mi{min}(\bigfwedge \mbb{UE}_{\alpha-1},\bigfwedge \mbb{U}_{\alpha-1})}{2}< \\
& \mi{min}(\bigfwedge \mbb{UE}_{\alpha-1},\bigfwedge \mbb{U}_{\alpha-1})\leq 1; \\[1mm]                     
& {\mc V}_\alpha(a)={\mc V}_\alpha(\delta(\alpha-1))\in (0,1];
\end{alignat*}
(g) holds.

Case 2.14.1.2:
$\bigfvee \mbb{D}_{\alpha-1}=\mi{max}(\bigfvee \mbb{DE}_{\alpha-1},\bigfvee \mbb{D}_{\alpha-1})=\mi{min}(\bigfwedge \mbb{UE}_{\alpha-1},\bigfwedge \mbb{U}_{\alpha-1})$.
We get two cases for $\bigfvee \mbb{D}_{\alpha-1}$.

Case 2.14.1.2.1:
There exists $\varepsilon^*\gle \delta(\alpha-1)^{r^*}\in \langle \mbb{S}\rangle\cup \mi{clo}$,
$\varepsilon^*\in \{\gz\}\cup \mi{GConj}_{\mc A}^{{\mc L}\cup \tilde{\mbb{W}}^*}$,
$\mi{atoms}(\varepsilon^*)\cup \mi{qatoms}(\varepsilon^*)\subseteq \mi{dom}({\mc V}_{\alpha-1})$, $r^*\in \mbb{Q}^+$, such that
$\bigfvee \mbb{D}_{\alpha-1}=\mi{min}(\bigfwedge \mbb{UE}_{\alpha-1},\bigfwedge \mbb{U}_{\alpha-1})=\left(\|\varepsilon^*\|^{{\mc V}_{\alpha-1}}\right)^{\frac{1}{r^*}}\in \mbb{D}_{\alpha-1}\underset{\text{(\ref{eq8jj}b)}}{\subseteq} [0,1)$.
We have that ${\mc ICC}(\alpha)$ holds.
Then $\mbb{E}_{\alpha-1}=\emptyset$;
for $\varepsilon_1=\varepsilon^*$, $\varepsilon_2=\gu$, $r=r^*$,
there does not exist $\varepsilon_1\gle (\varepsilon_2\mult \delta(\alpha-1)^r)=\varepsilon^*\gle (\gu\mult \delta(\alpha-1)^{r^*})=\varepsilon^*\gle \delta(\alpha-1)^{r^*}\in \langle \mbb{S}\rangle\cup \mi{clo}$,
$\varepsilon_1=\varepsilon^*\in \{\gz\}\cup \mi{GConj}_{\mc A}^{{\mc L}\cup \tilde{\mbb{W}}^*}$, 
$\mi{atoms}(\varepsilon_1)\cup \mi{qatoms}(\varepsilon_1)=\mi{atoms}(\varepsilon^*)\cup \mi{qatoms}(\varepsilon^*)\subseteq \mi{dom}({\mc V}_{\alpha-1})$,
$\|\varepsilon_1\|^{{\mc V}_{\alpha-1}}=\|\varepsilon^*\|^{{\mc V}_{\alpha-1}}<\|\varepsilon_2\|^{{\mc V}_{\alpha-1}}={\mc V}_{\alpha-1}(\gu)=1$,
$r=r^*\in \mbb{Q}^+$, satisfying
$\bigfvee \mbb{D}_{\alpha-1}=\mi{min}(\bigfwedge \mbb{UE}_{\alpha-1},\bigfwedge \mbb{U}_{\alpha-1})=\left(\frac{\|\varepsilon_1\|^{{\mc V}_{\alpha-1}}}
                                                                                                               {\|\varepsilon_2\|^{{\mc V}_{\alpha-1}}}\right)^{\frac{1}{r}}=
                                                                                                    \left(\frac{\|\varepsilon^*\|^{{\mc V}_{\alpha-1}}}
                                                                                                               {1}\right)^{\frac{1}{r^*}}=
                                                                                                    \left(\|\varepsilon^*\|^{{\mc V}_{\alpha-1}}\right)^{\frac{1}{r^*}}$;
$\|\varepsilon^*\|^{{\mc V}_{\alpha-1}}=\left(\|\varepsilon^*\|^{{\mc V}_{\alpha-1}}\right)^{\frac{r^*}{r^*}}\in [0,1)$, which is a contradiction.

Case 2.14.1.2.2:
There does not exist $\varepsilon^*\gle \delta(\alpha-1)^{r^*}\in \langle \mbb{S}\rangle\cup \mi{clo}$,
$\varepsilon^*\in \{\gz\}\cup \mi{GConj}_{\mc A}^{{\mc L}\cup \tilde{\mbb{W}}^*}$,
$\mi{atoms}(\varepsilon^*)\cup \mi{qatoms}(\varepsilon^*)\subseteq \mi{dom}({\mc V}_{\alpha-1})$, $r^*\in \mbb{Q}^+$, such that
$\bigfvee \mbb{D}_{\alpha-1}=\left(\|\varepsilon^*\|^{{\mc V}_{\alpha-1}}\right)^{\frac{1}{r^*}}\in \mbb{D}_{\alpha-1}$.
Then $0\leq \bigfvee \mbb{D}_{\alpha-1}\leq \sigma_{\alpha-1}\leq 1$,
$\gz\gle \delta(\alpha-1)\in \langle \mbb{S}\rangle$,
${\mc V}_{\alpha-1}(\gz)\in \mbb{D}_{\alpha-1}$,
$\bigfvee \mbb{D}_{\alpha-1}\neq {\mc V}_{\alpha-1}(\gz)=0$,
$0<\bigfvee \mbb{D}_{\alpha-1}\leq {\mc V}_\alpha(a)={\mc V}_\alpha(\delta(\alpha-1))=\sigma_{\alpha-1}\in (0,1]$;
(g) holds.

Case 2.14.2:
$\mbb{E}_{\alpha-1}\neq \emptyset$.
Then $\gz\gle \delta(\alpha-1)\in \langle \mbb{S}\rangle$,
$\gz\gle \delta(\alpha-1)\in \mbb{S}$;
by (\ref{eq8g}), there exists $\delta(\alpha-1)^{r^*}\geql \varepsilon^*\in \langle \mbb{S}\rangle\cup \mi{clo}$,
$r^*\in \mbb{Q}^+$, $\varepsilon^*\in \{\gz,\gu\}\cup \mi{GConj}_{\mc A}^{{\mc L}\cup \tilde{\mbb{W}}^*}$,
$\mi{atoms}(\varepsilon^*)\cup \mi{qatoms}(\varepsilon^*)\subseteq \mi{dom}({\mc V}_{\alpha-1})$, satisfying
$\sigma_{\alpha-1}=\left(\|\varepsilon^*\|^{{\mc V}_{\alpha-1}}\right)^{\frac{1}{r^*}}\in [0,1]$.
We distinguish two cases for $\delta(\alpha-1)^{r^*}\geql \varepsilon^*\in \langle \mbb{S}\rangle\cup \mi{clo}$.

Case 2.14.2.1:
$\delta(\alpha-1)^{r^*}\geql \varepsilon^*\in \langle \mbb{S}\rangle-\mi{clo}$.
Then $\delta(\alpha-1)\in \mi{atoms}(\mbb{S})\cup \mi{qatoms}(\mbb{S})$ and
$\delta(\alpha-1)^{r^*}\in \mi{GConj}_{{\mc A}^\gu}^{{\mc L}\cup \tilde{\mbb{W}}^*}=\mi{GConj}_{\mc A}^{{\mc L}\cup \tilde{\mbb{W}}^*}$.
We get three cases for $\varepsilon^*$.

Case 2.14.2.1.1:
$\varepsilon^*=\gz$.
Then $\gz\gle \delta(\alpha-1)\in \mbb{S}$,
$\delta(\alpha-1)^{r^*}\geql \varepsilon^*=\delta(\alpha-1)^{r^*}\geql \gz\in \langle \mbb{S}\rangle$,
$\delta(\alpha-1)^{r^*}\geql \gz\in \mbb{S}$;
there exists a contradiction of $\mbb{S}$, which is a contradiction that there does not exist a contradiction of $\mbb{S}$.

Case 2.14.2.1.2:
There exists $a^*\in \mi{atoms}(\varepsilon^*)\cup \mi{qatoms}(\varepsilon^*)$ such that $a^*\geql \gz\in \mbb{S}$.
Then $\gz\gle \delta(\alpha-1)\in \mbb{S}$,
$\varepsilon^*\not\in \{\gz,\gu\}$,
$\varepsilon^*\in \mi{GConj}_{\mc A}^{{\mc L}\cup \tilde{\mbb{W}}^*}$,
$\delta(\alpha-1)^{r^*}\geql \varepsilon^*\in \langle \mbb{S}\rangle$,
$\delta(\alpha-1)^{r^*}\geql \varepsilon^*\in \mbb{S}$;
there exists a contradiction of $\mbb{S}$, which is a contradiction that there does not exist a contradiction of $\mbb{S}$.

Case 2.14.2.1.3:
$\varepsilon^*\neq \gz$, and for all $a\in \mi{atoms}(\varepsilon^*)\cup \mi{qatoms}(\varepsilon^*)$, $a\geql \gz\not\in \mbb{S}$.
Then $\delta(\alpha-1)^{r^*}\geql \varepsilon^*\in \langle \mbb{S}\rangle-\mi{clo}$,
$\varepsilon^*\in \{\gu\}\cup \mi{GConj}_{{\mc A}^\gu}^{{\mc L}\cup \tilde{\mbb{W}}^*}=\{\gu\}\cup \mi{GConj}_{\mc A}^{{\mc L}\cup \tilde{\mbb{W}}^*}$,
${\mc A}^\gu=\mi{atoms}(\mbb{S})\cup \{\gu\}\cup (\mi{tcons}(\mbb{S})\cap \overline{C}_{\mc L})\cup \mi{qatoms}(\mbb{S})\subseteq
             \mi{GAtom}_{{\mc L}\cup \tilde{\mbb{W}}^*}\cup \{\gu\}\cup \overline{C}_{\mc L}\cup \mi{GQAtom}_{{\mc L}\cup \tilde{\mbb{W}}^*}$,
$\delta(\alpha-1)^{r^*}\geql \varepsilon^*\in \mi{GOrdLit}_{{\mc A}^\gu}^{{\mc L}\cup \tilde{\mbb{W}}^*}\subseteq
                                              \mi{GOrdLit}_{\mi{GAtom}_{{\mc L}\cup \tilde{\mbb{W}}^*}\cup \{\gu\}\cup \overline{C}_{\mc L}\cup \mi{GQAtom}_{{\mc L}\cup \tilde{\mbb{W}}^*}}^{{\mc L}\cup \tilde{\mbb{W}}^*}$,
$\delta(\alpha-1)\in \mi{atoms}(\mbb{S})\cup \mi{qatoms}(\mbb{S})$,
$\delta(\alpha-1)\not\in \mi{dom}({\mc V}_{\alpha-1})\supseteq \mi{atoms}(\varepsilon^*)\cup \mi{qatoms}(\varepsilon^*)$,
$\delta(\alpha-1)^{r^*}\neq \varepsilon^*$;
$\delta(\alpha-1)^{r^*}\geql \varepsilon^*$ is not a contradiction or a tautology;
$\gz\gle \delta(\alpha-1)\in \mbb{S}$,
$\mi{atoms}(\varepsilon^*)\cup \mi{tcons}(\varepsilon^*)\cup \mi{qatoms}(\varepsilon^*)\subseteq {\mc A}^\gu=\mi{atoms}(\mbb{S})\cup \{\gu\}\cup (\mi{tcons}(\mbb{S})\cap \overline{C}_{\mc L})\cup \mi{qatoms}(\mbb{S})$;
for all $a\in \mi{atoms}(\varepsilon^*)\cup \mi{qatoms}(\varepsilon^*)\subseteq \mi{atoms}(\mbb{S})\cup \mi{qatoms}(\mbb{S})$, $\gz\gle a\underset{\text{(\ref{eq8az})}}{\in} \mbb{S}$;
$\{\delta(\alpha-1)^{r^*}\geql \varepsilon^*\}\subseteq \mbb{S}$ is guarded with respect to $\mbb{S}$;
$\delta(\alpha-1)^{r^*}\geql \varepsilon^*=\mi{reduced}(\delta(\alpha-1)^{r^*}\geql \varepsilon^*)\in \mi{clo}$, which is a contradiction with $\delta(\alpha-1)^{r^*}\geql \varepsilon^*\not\in \mi{clo}$.

Case 2.14.2.2:
$\delta(\alpha-1)^{r^*}\geql \varepsilon^*\in \mi{clo}$.
Then there exist $\{l_0^*,\dots,l_{n^*}^*\}\subseteq \mbb{S}$ being guarded with respect to $\mbb{S}$,
$\langle l_0^*\rangle,\dots,\langle l_{n^*}^*\rangle\in \langle \mbb{S}\rangle$, $r_0^*,\dots,r_{n^*}^*\in \mbb{Q}^+$ satisfying
$\delta(\alpha-1)^{r^*}\geql \varepsilon^*=\mi{reduced}(\bigmult_{i=0}^{n^*} \langle l_i^*\rangle^{r_i^*})\in \mi{clo}$;
by (\ref{eq8g}b), ${\mc V}_\alpha(a)={\mc V}_\alpha(\delta(\alpha-1))=\sigma_{\alpha-1}=\left(\|\varepsilon^*\|^{{\mc V}_{\alpha-1}}\right)^{\frac{1}{r^*}}\in (0,1]$;
(g) holds.

So, in both Cases 2.13 and 2.14, (g) holds.
Thus, in Case 2, (a--g) hold.
\qed
\end{proof}

\subsection{Full proof of the statement (\ref{eq8ff}) of Theorem \ref{T3}} 
\label{S7.13}

\begin{proof}
For all $\alpha\leq \xi\leq \omega$ satisfying $\alpha<\omega$,
by (\ref{eq8f}a), ${\mc V}_\alpha$ is a partial valuation ${\mc V}_\alpha : \mi{tcons}(\mbb{S})\cup \delta[\alpha]\longrightarrow [0,1]$,
$\mi{dom}({\mc V}_\alpha)=\mi{tcons}(\mbb{S})\cup \delta[\alpha]\subseteq {\mc A}$;
for all $\alpha\leq \xi\leq \omega$, $\delta[\alpha]\subseteq \delta[\xi]$; 
either $\xi<\omega$ or $\xi=\omega$,
either $\xi<\omega$, 
$\bigcup_{\alpha\leq \xi\leq \omega,\, \alpha<\omega} \delta[\alpha]=\bigcup_{\alpha\leq \xi<\omega} \delta[\alpha]=\delta[\xi]$,
or $\xi=\omega$,
$\bigcup_{\alpha\leq \xi\leq \omega,\, \alpha<\omega} \delta[\alpha]=\bigcup_{\alpha<\xi=\omega} \delta[\alpha]=\delta[\xi]$;
$\bigcup_{\alpha\leq \xi\leq \omega,\, \alpha<\omega} \delta[\alpha]=\delta[\xi]$;
for all $\alpha\leq \xi\leq \omega$ satisfying $\alpha<\omega$, ${\mc V}_\alpha\subseteq {\mc V}$;
(b) holds;
for all $a\in \mi{dom}({\mc V})={\mc A}=\mi{atoms}(\mbb{S})\cup \mi{tcons}(\mbb{S})\cup \mi{qatoms}(\mbb{S})=\mi{tcons}(\mbb{S})\cup \delta[\xi]$, there exist $\alpha<\xi\leq \omega$ satisfying 
$a\in \mi{tcons}(\mbb{S})\cup \{\delta(\alpha)\}$,
$\alpha+1\leq \xi\leq \omega$, $\alpha+1<\omega$,
$a\in \mi{dom}({\mc V}_{\alpha+1})=\mi{tcons}(\mbb{S})\cup \delta[\alpha+1]$,
${\mc V}(a)={\mc V}_{\alpha+1}(a)\in [0,1]$;
for all $a_1, a_2\in \mi{dom}({\mc V})=\mi{tcons}(\mbb{S})\cup \delta[\xi]$,
there exist $\alpha_1, \alpha_2<\xi\leq \omega$ satisfying that
for both $i$,
$a_i\in \mi{tcons}(\mbb{S})\cup \{\delta(\alpha_i)\}$,
$\alpha_i+1\leq \xi\leq \omega$, $\alpha_i+1<\omega$,
$a_i\in \mi{dom}({\mc V}_{\alpha_i+1})=\mi{tcons}(\mbb{S})\cup \delta[\alpha_i+1]$;
$\alpha_1+1, \alpha_2+1\leq \mi{max}(\alpha_1+1,\alpha_2+1)\leq \xi\leq \omega$, $\mi{max}(\alpha_1+1,\alpha_2+1)<\omega$,
${\mc V}_{\alpha_1+1}, {\mc V}_{\alpha_2+1}\underset{\text{(\ref{eq8f}b)}}{\subseteq} {\mc V}_{\mi{max}(\alpha_1+1,\alpha_2+1)}$,
$\mi{dom}({\mc V}_{\alpha_1+1}), \mi{dom}({\mc V}_{\alpha_2+1})\subseteq \mi{dom}({\mc V}_{\mi{max}(\alpha_1+1,\alpha_2+1)})$, 
$a_1, a_2\in \mi{dom}({\mc V}_{\alpha_1})\cup \mi{dom}({\mc V}_{\alpha_2})\subseteq \mi{dom}({\mc V}_{\mi{max}(\alpha_1,\alpha_2)})$;
if ${\mc V}(a_1)={\mc V}_{\mi{max}(\alpha_1+1,\alpha_2+1)}(a_1)\neq {\mc V}(a_2)={\mc V}_{\mi{max}(\alpha_1+1,\alpha_2+1)}(a_2)$, $a_1\neq a_2$;
$\mi{dom}({\mc V})=\mi{dom}(\bigcup_{\alpha\leq \xi\leq \omega,\, \alpha<\omega} {\mc V}_\alpha)=
 \bigcup_{\alpha\leq \xi\leq \omega,\, \alpha<\omega} \mi{dom}({\mc V}_\alpha)=
 \bigcup_{\alpha\leq \xi\leq \omega,\, \alpha<\omega} \mi{tcons}(\mbb{S})\cup \delta[\alpha]=
 \mi{tcons}(\mbb{S})\cup \bigcup_{\alpha\leq \xi\leq \omega,\, \alpha<\omega} \delta[\alpha]=
 {\mc A}=\mi{tcons}(\mbb{S})\cup \delta[\xi]$;
${\mc V}$ is a partial valuation ${\mc V} : {\mc A}\longrightarrow [0,1]$;
(a) holds.

For all $\varepsilon_1, \varepsilon_2\in \{\gu\}\cup \mi{GConj}_{{\mc A}^\gu}^{{\mc L}\cup \tilde{\mbb{W}}^*}$,
for both $i$,
$\mi{atoms}(\varepsilon_i)\cup \mi{qatoms}(\varepsilon_i)\subseteq \mi{atoms}(\varepsilon_i)\cup \mi{tcons}(\varepsilon_i)\cup \mi{qatoms}(\varepsilon_i)\subseteq {\mc A}^\gu\subseteq \mi{dom}({\mc V})={\mc A}$;
(c) holds;
for both $i$,
$\mi{atoms}(\varepsilon_i)\cup \mi{qatoms}(\varepsilon_i)\subseteq \mi{dom}({\mc V})=\mi{tcons}(\mbb{S})\cup \delta[\xi]$,
$\mi{atoms}(\varepsilon_i)\cup \mi{qatoms}(\varepsilon_i)\subseteq_{\mc F} \delta[\xi]$;
there exists $\alpha_i\leq \xi\leq \omega$ satisfying 
$\alpha_i<\omega$,
$\delta[\alpha_i]\subseteq_{\mc F} \delta[\xi]$,
$\mi{atoms}(\varepsilon_i)\cup \mi{qatoms}(\varepsilon_i)\subseteq \delta[\alpha_i]\subseteq \mi{dom}({\mc V}_{\alpha_i})$;
$\alpha_1, \alpha_2\leq \mi{max}(\alpha_1,\alpha_2)\leq \xi\leq \omega$, $\mi{max}(\alpha_1,\alpha_2)<\omega$,
${\mc V}_{\alpha_1}, {\mc V}_{\alpha_2}\underset{\text{(\ref{eq8f}b)}}{\subseteq} {\mc V}_{\mi{max}(\alpha_1,\alpha_2)}$,
$\mi{dom}({\mc V}_{\alpha_1}), \mi{dom}({\mc V}_{\alpha_2})\subseteq \mi{dom}({\mc V}_{\mi{max}(\alpha_1,\alpha_2)})$,
$\mi{atoms}(\varepsilon_1)\cup \mi{qatoms}(\varepsilon_1), \mi{atoms}(\varepsilon_2)\cup \mi{qatoms}(\varepsilon_2)\subseteq \mi{dom}({\mc V}_{\mi{max}(\alpha_1,\alpha_2)})$;
if $\varepsilon_1\geql \varepsilon_2\in \mi{clo}$,
$\|\varepsilon_1\|^{\mc V}\overset{\text{(b)}}{=\!\!=} \|\varepsilon_1\|^{{\mc V}_{\mi{max}(\alpha_1,\alpha_2)}}\overset{\text{(\ref{eq8f}c)}}{=\!\!=}
 \|\varepsilon_2\|^{{\mc V}_{\mi{max}(\alpha_1,\alpha_2)}}\overset{\text{(b)}}{=\!\!=} \|\varepsilon_2\|^{\mc V}$;
(d) holds;
if $\varepsilon_1\gleq \varepsilon_2\in \mi{clo}$,
$\|\varepsilon_1\|^{\mc V}\overset{\text{(b)}}{=\!\!=} \|\varepsilon_1\|^{{\mc V}_{\mi{max}(\alpha_1,\alpha_2)}}\underset{\text{(\ref{eq8f}d)}}{\leq}
 \|\varepsilon_2\|^{{\mc V}_{\mi{max}(\alpha_1,\alpha_2)}}\overset{\text{(b)}}{=\!\!=} \|\varepsilon_2\|^{\mc V}$;
(e) holds;
if $\varepsilon_1\gle \varepsilon_2\in \mi{clo}$,
$\|\varepsilon_1\|^{\mc V}\overset{\text{(b)}}{=\!\!=} \|\varepsilon_1\|^{{\mc V}_{\mi{max}(\alpha_1,\alpha_2)}}\underset{\text{(\ref{eq8f}e)}}{<}
 \|\varepsilon_2\|^{{\mc V}_{\mi{max}(\alpha_1,\alpha_2)}}\overset{\text{(b)}}{=\!\!=} \|\varepsilon_2\|^{\mc V}$;
(f) holds.

For all $a\in \delta[\xi]\subseteq \mi{dom}({\mc V})$, there exist $\alpha<\xi\leq \omega$ satisfying
$a=\delta(\alpha)$,
$\alpha+1\leq \xi\leq \omega$, $\alpha+1<\omega$,
$a\in \delta[\alpha+1]\subseteq \mi{dom}({\mc V}_{\alpha+1})$;
if $a\geql \gz\in \langle \mbb{S}\rangle$,
${\mc V}(a)\overset{\text{(b)}}{=\!\!=} {\mc V}_{\alpha+1}(a)\overset{\text{(\ref{eq8f}f)}}{=\!\!=} 0$;
(g) holds;
if $\gz\gle a\in \langle \mbb{S}\rangle$,
${\mc V}(a)\overset{\text{(b)}}{=\!\!=} {\mc V}_{\alpha+1}(a)\underset{\text{(\ref{eq8f}g)}}{\in} (0,1]$;
(h) holds.

So, (\ref{eq8ff}) holds.
\qed
\end{proof}

\subsection{Full proof of the statement (\ref{eq8k}) of Theorem \ref{T3}} 
\label{S7.14}

\begin{proof}
We proceed by induction on $1\leq \mi{card}(A)<\omega$.

Case 1 (the base case):
$\mi{card}(A)=1$.
Then there exist $a\in A=\{a\}\subseteq \mi{atoms}(\mi{clo}^{\mc H}(S))\cup \mi{tcons}(\mi{clo}^{\mc H}(S))\cup \mi{qatoms}(\mi{clo}^{\mc H}(S))$,
a deduction $C_1,\dots,C_n$, $C_\kappa\in \mi{GOrdCl}_{{\mc L}\cup \tilde{\mbb{W}}}$, $n\geq 1$, of $C_n$ from $S$ by order hyperresolution,
an associated first-order language ${\mc L}_n$, $C_n\in S_n\subseteq \mi{GOrdCl}_{{\mc L}_n}$ satisfying
$A=\{a\}\subseteq \mi{atoms}(C_n)\cup \mi{tcons}(C_n)\cup \mi{qatoms}(C_n)\subseteq \mi{atoms}(S_n)\cup \mi{tcons}(S_n)\cup \mi{qatoms}(S_n)$;
(\ref{eq8k}) holds.

Case 2 (the induction case):
$2\leq \mi{card}(A)<\omega$.
Then there exists $a\in A\subseteq \mi{atoms}(\mi{clo}^{\mc H}(S))\cup \mi{tcons}(\mi{clo}^{\mc H}(S))\cup \mi{qatoms}(\mi{clo}^{\mc H}(S))$;
$\emptyset\neq A-\{a\}\subset A\subseteq \mi{atoms}(\mi{clo}^{\mc H}(S))\cup \mi{tcons}(\mi{clo}^{\mc H}(S))\cup \mi{qatoms}(\mi{clo}^{\mc H}(S))$,
$1\leq \mi{card}(A-\{a\})=\mi{card}(A)-1<\mi{card}(A)<\omega$;
by induction hypothesis for $A-\{a\}$, there exist a deduction $C_1,\dots,C_{n_1}$, $C_\kappa\in \mi{GOrdCl}_{{\mc L}\cup \tilde{\mbb{W}}}$, $n_1\geq 1$, from $S$ by order hyperresolution,
an associated first-order language ${\mc L}_{n_1}$, $S_{n_1}\subseteq \mi{GOrdCl}_{{\mc L}_{n_1}}$ satisfying
$A-\{a\}\subseteq \mi{atoms}(S_{n_1})\cup \mi{tcons}(S_{n_1})\cup \mi{qatoms}(S_{n_1})$;
there exist a deduction $D_1,\dots,D_{n_2}$, $D_\kappa\in \mi{GOrdCl}_{{\mc L}\cup \tilde{\mbb{W}}}$, $n_2\geq 1$, of $D_{n_2}$ from $S$ by order hyperresolution,
associated first-order languages ${\mc L}_\kappa^2$, $S_\kappa^2\subseteq \mi{GOrdCl}_{{\mc L}_\kappa^2}$, $\kappa=0,\dots,n_2$, satisfying
$D_{n_2}\in S_{n_2}^2$ and $a\in \mi{atoms}(D_{n_2})\cup \mi{tcons}(D_{n_2})\cup \mi{qatoms}(D_{n_2})\subseteq \mi{atoms}(S_{n_2}^2)\cup \mi{tcons}(S_{n_2}^2)\cup \mi{qatoms}(S_{n_2}^2)$.
We prove the following statement:
\begin{alignat}{1}
\label{eq8kk}
& \begin{minipage}[t]{\linewidth-15mm}
  For all $1\leq \eta\leq n_2$,
  there exist a deduction $C_1,\dots,C_{n_1},C_{n_1+1},\dots,C_{n_1+\eta}$, $C_\kappa\in \mi{GOrdCl}_{{\mc L}\cup \tilde{\mbb{W}}}$, $n_1+\eta\geq 1$, from $S$ by order hyperresolution,
  an associated first-order language ${\mc L}_{n_1+\eta}={\mc L}_{n_1}\cup {\mc L}_\eta^2$, $S_{n_1+\eta}\subseteq \mi{GOrdCl}_{{\mc L}_{n_1+\eta}}$ such that
  $\mi{atoms}(S_\eta^2)\cup \mi{tcons}(S_\eta^2)\cup \mi{qatoms}(S_\eta^2)\subseteq \mi{atoms}(S_{n_1+\eta})\cup \{\gz,\gu\}\cup \mi{tcons}(S_{n_1+\eta})\cup \mi{qatoms}(S_{n_1+\eta})$.
  \end{minipage}
\end{alignat}
We proceed by induction on $1\leq \eta\leq n_2$.

Case 2.1 (the base case):
$\eta=1$.
Then ${\mc L}_0^2={\mc L}$;
${\mc L}_{n_1}$ is an expansion of ${\mc L}_0^2={\mc L}$ and a reduct of ${\mc L}\cup \tilde{\mbb{W}}$;
$S_0^2=\emptyset$,
$S_{n_1}\subseteq \mi{GOrdCl}_{{\mc L}_{n_1}}$,
$D_1\in \mi{ordtcons}(S)\cup \mi{GInst}_{{\mc L}_0^2}(S)\subseteq \mi{ordtcons}(S)\cup \mi{GInst}_{{\mc L}_{n_1}}(S)\subseteq \mi{GOrdCl}_{{\mc L}_{n_1}}\subseteq \mi{GOrdCl}_{{\mc L}\cup \tilde{\mbb{W}}}$,
${\mc L}_1^2={\mc L}_0^2$, 
$S_1^2=\{D_1\}=S_0^2\cup \{D_1\}\subseteq \mi{GOrdCl}_{{\mc L}_1^2}$,
$n_1+1>n_1\geq 1$.
We put 
$C_{n_1+1}=D_1\in \mi{ordtcons}(S)\cup \mi{GInst}_{{\mc L}_{n_1}}(S)\subseteq \mi{GOrdCl}_{{\mc L}_{n_1}}\subseteq \mi{GOrdCl}_{{\mc L}\cup \tilde{\mbb{W}}}$,
${\mc L}_{n_1+1}={\mc L}_{n_1}$,
$S_{n_1+1}=S_{n_1}\cup \{C_{n_1+1}\}\subseteq \mi{GOrdCl}_{{\mc L}_{n_1+1}}=\mi{GOrdCl}_{{\mc L}_{n_1}}$.
Hence, ${\mc L}_{n_1+1}={\mc L}_{n_1}={\mc L}_{n_1}\cup {\mc L}_1^2={\mc L}_{n_1}\cup {\mc L}_0^2$,
$\mi{atoms}(S_1^2)\cup \mi{tcons}(S_1^2)\cup \mi{qatoms}(S_1^2)=
 \mi{atoms}(D_1)\cup \mi{tcons}(D_1)\cup \mi{qatoms}(D_1)=
 \mi{atoms}(C_{n_1+1})\cup \mi{tcons}(C_{n_1+1})\cup \mi{qatoms}(C_{n_1+1})\subseteq
 \mi{atoms}(S_{n_1+1})\cup \{\gz,\gu\}\cup \mi{tcons}(S_{n_1+1})\cup \mi{qatoms}(S_{n_1+1})$;
$C_1,\dots,C_{n_1},C_{n_1+1}$, $C_\kappa\in \mi{GOrdCl}_{{\mc L}\cup \tilde{\mbb{W}}}$, $n_1+1>1$, is a deduction from $S$ by order hyperresolution
with an associated first-order language ${\mc L}_{n_1+1}={\mc L}_{n_1}\cup {\mc L}_1^2$ and $S_{n_1+1}\subseteq \mi{GOrdCl}_{{\mc L}_{n_1+1}}$ satisfying
$\mi{atoms}(S_1^2)\cup \mi{tcons}(S_1^2)\cup \mi{qatoms}(S_1^2)\subseteq \mi{atoms}(S_{n_1+1})\cup \{\gz,\gu\}\cup \mi{tcons}(S_{n_1+1})\cup \mi{qatoms}(S_{n_1+1})$;
(\ref{eq8kk}) holds.

Case 2.2 (the induction case):
$2\leq \eta\leq n_2$. 
Then, by induction hypothesis for $1\leq \eta-1<\eta\leq n_2$, 
there exist a deduction $C_1,\dots,C_{n_1},C_{n_1+1},\dots,C_{n_1+\eta-1}$, $C_\kappa\in \mi{GOrdCl}_{{\mc L}\cup \tilde{\mbb{W}}}$, $n_1+\eta-1\geq 1$, from $S$ by order hyperresolution,
an associated first-order language ${\mc L}_{n_1+\eta-1}={\mc L}_{n_1}\cup {\mc L}_{\eta-1}^2$, $S_{n_1+\eta-1}\subseteq \mi{GOrdCl}_{{\mc L}_{n_1+\eta-1}}$ satisfying 
$\mi{atoms}(S_{\eta-1}^2)\cup \mi{tcons}(S_{\eta-1}^2)\cup \mi{qatoms}(S_{\eta-1}^2)\subseteq \mi{atoms}(S_{n_1+\eta-1})\cup \{\gz,\gu\}\cup \mi{tcons}(S_{n_1+\eta-1})\cup \mi{qatoms}(S_{n_1+\eta-1})$;
$D_\eta\in \mi{ordtcons}(S)\cup \mi{GInst}_{{\mc L}_{\eta-1}^2}(S)$
or there exist $1\leq j_1,\dots,j_m\leq \eta-1$ satisfying that $D_\eta$ is an order resolvent of $D_{j_1},\dots,D_{j_m}\in S_{\eta-1}^2\subseteq \mi{GOrdCl}_{{\mc L}_{\eta-1}^2}$ 
applying Rule (\cref{ceq4hr0}) ((\cref{ceq4hr00}), (\cref{ceq4hr000}), (\cref{ceq4hr0000}), (\cref{ceq4hr1}), (\cref{ceq4hr2}), (\cref{ceq4hr3}), (\cref{ceq4hr4})) with respect to $\eta-1$, ${\mc L}_{\eta-1}^2$, and $S_{\eta-1}^2$.
We get nine cases for $D_\eta$.

Case 2.2.1:
$D_\eta\in \mi{ordtcons}(S)\cup \mi{GInst}_{{\mc L}_{\eta-1}^2}(S)$.
Then ${\mc L}_{n_1+\eta-1}={\mc L}_{n_1}\cup {\mc L}_{\eta-1}^2$;
${\mc L}_{n_1+\eta-1}$ is an expansion of ${\mc L}$ and a reduct of ${\mc L}\cup \tilde{\mbb{W}}$;
$S_{n_1+\eta-1}\subseteq \mi{GOrdCl}_{{\mc L}_{n_1+\eta-1}}$,
$D_\eta\in \mi{ordtcons}(S)\cup \mi{GInst}_{{\mc L}_{\eta-1}^2}(S)\subseteq \mi{ordtcons}(S)\cup \mi{GInst}_{{\mc L}_{n_1+\eta-1}}(S)\subseteq \mi{GOrdCl}_{{\mc L}_{n_1+\eta-1}}\subseteq \mi{GOrdCl}_{{\mc L}\cup \tilde{\mbb{W}}}$,
${\mc L}_\eta^2={\mc L}_{\eta-1}^2$, 
$S_\eta^2=S_{\eta-1}^2\cup \{D_\eta\}\subseteq \mi{GOrdCl}_{{\mc L}_\eta^2}$,
$n_1+\eta>n_1+\eta-1\geq 1$.
We put 
$C_{n_1+\eta}=D_\eta\in \mi{ordtcons}(S)\cup \mi{GInst}_{{\mc L}_{n_1+\eta-1}}(S)\subseteq \mi{GOrdCl}_{{\mc L}_{n_1+\eta-1}}\subseteq \mi{GOrdCl}_{{\mc L}\cup \tilde{\mbb{W}}}$,
${\mc L}_{n_1+\eta}={\mc L}_{n_1+\eta-1}$,
$S_{n_1+\eta}=S_{n_1+\eta-1}\cup \{C_{n_1+\eta}\}\subseteq \mi{GOrdCl}_{{\mc L}_{n_1+\eta}}=\mi{GOrdCl}_{{\mc L}_{n_1+\eta-1}}$.
Hence, ${\mc L}_{n_1+\eta}={\mc L}_{n_1+\eta-1}={\mc L}_{n_1}\cup {\mc L}_\eta^2={\mc L}_{n_1}\cup {\mc L}_{\eta-1}^2$,
$\mi{atoms}(S_{\eta-1}^2)\cup \mi{tcons}(S_{\eta-1}^2)\cup \mi{qatoms}(S_{\eta-1}^2)\subseteq \mi{atoms}(S_{n_1+\eta-1})\cup \{\gz,\gu\}\cup \mi{tcons}(S_{n_1+\eta-1})\cup \mi{qatoms}(S_{n_1+\eta-1})$,
$\mi{atoms}(S_\eta^2)\cup \mi{tcons}(S_\eta^2)\cup \mi{qatoms}(S_\eta^2)=
 \mi{atoms}(S_{\eta-1}^2\cup \{D_\eta\})\cup \mi{tcons}(S_{\eta-1}^2\cup \{D_\eta\})\cup \mi{qatoms}(S_{\eta-1}^2\cup \{D_\eta\})=
 \mi{atoms}(S_{\eta-1}^2)\cup \mi{atoms}(D_\eta)\cup \mi{tcons}(S_{\eta-1}^2)\cup \mi{tcons}(D_\eta)\cup \mi{qatoms}(S_{\eta-1}^2)\cup \mi{qatoms}(D_\eta)\subseteq
 \mi{atoms}(S_{n_1+\eta})\cup \{\gz,\gu\}\cup \mi{tcons}(S_{n_1+\eta})\cup \mi{qatoms}(S_{n_1+\eta})=
 \mi{atoms}(S_{n_1+\eta-1}\cup \{C_{n_1+\eta}\})\cup \{\gz,\gu\}\cup \mi{tcons}(S_{n_1+\eta-1}\cup \{C_{n_1+\eta}\})\cup \mi{qatoms}(S_{n_1+\eta-1}\cup \{C_{n_1+\eta}\})=
 \mi{atoms}(S_{n_1+\eta-1})\cup \mi{atoms}(C_{n_1+\eta})\cup \{\gz,\gu\}\cup \mi{tcons}(S_{n_1+\eta-1})\cup \mi{tcons}(C_{n_1+\eta})\cup \mi{qatoms}(S_{n_1+\eta-1})\cup \mi{qatoms}(C_{n_1+\eta})$;
$C_1,\dots,C_{n_1},C_{n_1+1},\dots,C_{n_1+\eta}$, $C_\kappa\in \mi{GOrdCl}_{{\mc L}\cup \tilde{\mbb{W}}}$, $n_1+\eta>1$, is a deduction from $S$ by order hyperresolution
with an associated first-order language ${\mc L}_{n_1+\eta}={\mc L}_{n_1}\cup {\mc L}_\eta^2$ and $S_{n_1+\eta}\subseteq \mi{GOrdCl}_{{\mc L}_{n_1+\eta}}$ satisfying 
$\mi{atoms}(S_\eta^2)\cup \mi{tcons}(S_\eta^2)\cup \mi{qatoms}(S_\eta^2)\subseteq \mi{atoms}(S_{n_1+\eta})\cup \{\gz,\gu\}\cup \mi{tcons}(S_{n_1+\eta})\cup \mi{qatoms}(S_{n_1+\eta})$;
(\ref{eq8kk}) holds.

Case 2.2.2:
There exist $1\leq j_1,\dots,j_m\leq \eta-1$, $m\geq 1$, such that $D_\eta$ is an order hyperresolvent of $D_{j_1},\dots,D_{j_m}\in S_{\eta-1}^2\subseteq \mi{GOrdCl}_{{\mc L}_{\eta-1}^2}$
applying Rule (\cref{ceq4hr0}) with respect to $\eta-1$, ${\mc L}_{\eta-1}^2$, and $S_{\eta-1}^2$ satisfying that
$D_{j_1}=l_{j_1}^\#\vee D_{j_1}^\#,\dots,D_{j_m}=l_{j_m}^\#\vee D_{j_m}^\#\in S_{\eta-1}^2\subseteq \mi{GOrdCl}_{{\mc L}_{\eta-1}^2}$,
$l_{j_1}^\#,\dots,l_{j_m}^\#\in \mi{GOrdLit}_{{\mc L}_{\eta-1}^2}$;
for all $1\leq k<k'\leq m$, $D_{j_k}=l_{j_k}^\#\vee D_{j_k}^\#\neq D_{j_{k'}}=l_{j_{k'}}^\#\vee D_{j_{k'}}^\#$ and $l_{j_k}^\#\neq l_{j_{k'}}^\#$;
$\{l_{j_1}^\#,\dots,l_{j_m}^\#\}\subseteq \mi{GOrdCl}_{{\mc L}_{\eta-1}^2}$ is minimal with respect to $\subseteq$ which there exists a contradiction of;
$D_\eta=\bigvee_{k=1}^m D_{j_k}^\#$.
Then ${\mc L}_{n_1+\eta-1}$ is an expansion of ${\mc L}$ and a reduct of ${\mc L}\cup \tilde{\mbb{W}}$;
$S_{n_1+\eta-1}\subseteq \mi{GOrdCl}_{{\mc L}_{n_1+\eta-1}}$,
$\mi{atoms}(D_\eta)\cup \mi{tcons}(D_\eta)\cup \mi{qatoms}(D_\eta)=
 \mi{atoms}(\bigvee_{k=1}^m D_{j_k}^\#)\cup \mi{tcons}(\bigvee_{k=1}^m D_{j_k}^\#)\cup \mi{qatoms}(\bigvee_{k=1}^m D_{j_k}^\#)\subseteq
 \mi{atoms}(S_{\eta-1}^2)\cup \mi{tcons}(S_{\eta-1}^2)\cup \mi{qatoms}(S_{\eta-1}^2)$,
${\mc L}_\eta^2={\mc L}_{\eta-1}^2$,
$S_\eta^2=S_{\eta-1}^2\cup \{D_\eta\}\subseteq \mi{GOrdCl}_{{\mc L}_\eta^2}$,
$n_1+\eta>n_1+\eta-1\geq 1$.
We put 
$C_{n_1+\eta}=\gz\gle \gu\in \mi{ordtcons}(S)\cup \mi{GInst}_{{\mc L}_{n_1+\eta-1}}(S)\subseteq \mi{GOrdCl}_{{\mc L}_{n_1+\eta-1}}\subseteq \mi{GOrdCl}_{{\mc L}\cup \tilde{\mbb{W}}}$,
${\mc L}_{n_1+\eta}={\mc L}_{n_1+\eta-1}$,
$S_{n_1+\eta}=S_{n_1+\eta-1}\cup \{C_{n_1+\eta}\}\subseteq \mi{GOrdCl}_{{\mc L}_{n_1+\eta}}=\mi{GOrdCl}_{{\mc L}_{n_1+\eta-1}}$.
Hence, ${\mc L}_{n_1+\eta}={\mc L}_{n_1+\eta-1}={\mc L}_{n_1}\cup {\mc L}_\eta^2={\mc L}_{n_1}\cup {\mc L}_{\eta-1}^2$,
$\mi{atoms}(D_\eta)\cup \mi{tcons}(D_\eta)\cup \mi{qatoms}(D_\eta)\subseteq \mi{atoms}(S_{\eta-1}^2)\cup \mi{tcons}(S_{\eta-1}^2)\cup \mi{qatoms}(S_{\eta-1}^2)\subseteq 
 \mi{atoms}(S_{n_1+\eta-1})\cup \{\gz,\gu\}\cup \mi{tcons}(S_{n_1+\eta-1})\cup \mi{qatoms}(S_{n_1+\eta-1})$,
$\mi{atoms}(S_\eta^2)\cup \mi{tcons}(S_\eta^2)\cup \mi{qatoms}(S_\eta^2)=
 \mi{atoms}(S_{\eta-1}^2\cup \{D_\eta\})\cup \mi{tcons}(S_{\eta-1}^2\cup \{D_\eta\})\cup \mi{qatoms}(S_{\eta-1}^2\cup \{D_\eta\})=
 \mi{atoms}(S_{\eta-1}^2)\cup \mi{atoms}(D_\eta)\cup \mi{tcons}(S_{\eta-1}^2)\cup \mi{tcons}(D_\eta)\cup \mi{qatoms}(S_{\eta-1}^2)\cup \mi{qatoms}(D_\eta)=
 \mi{atoms}(S_{\eta-1}^2)\cup \mi{tcons}(S_{\eta-1}^2)\cup \mi{qatoms}(S_{\eta-1}^2)\subseteq
 \mi{atoms}(S_{n_1+\eta})\cup \{\gz,\gu\}\cup \mi{tcons}(S_{n_1+\eta})\cup \mi{qatoms}(S_{n_1+\eta})=
 \mi{atoms}(S_{n_1+\eta-1}\cup \{C_{n_1+\eta}\})\cup \{\gz,\gu\}\cup \mi{tcons}(S_{n_1+\eta-1}\cup \{C_{n_1+\eta}\})\cup \mi{qatoms}(S_{n_1+\eta-1}\cup \{C_{n_1+\eta}\})=
 \mi{atoms}(S_{n_1+\eta-1})\cup \mi{atoms}(C_{n_1+\eta})\cup \mi{tcons}(S_{n_1+\eta-1})\cup \mi{tcons}(C_{n_1+\eta})\cup \mi{qatoms}(S_{n_1+\eta-1})\cup \mi{qatoms}(C_{n_1+\eta})=
 \mi{atoms}(S_{n_1+\eta-1})\cup \mi{atoms}(\gz\gle \gu)\cup \mi{tcons}(S_{n_1+\eta-1})\cup \mi{tcons}(\gz\gle \gu)\cup \mi{qatoms}(S_{n_1+\eta-1})\cup \mi{qatoms}(\gz\gle \gu)=
 \mi{atoms}(S_{n_1+\eta-1})\cup \{\gz,\gu\}\cup \mi{tcons}(S_{n_1+\eta-1})\cup \mi{qatoms}(S_{n_1+\eta-1})$;
$C_1,\dots,C_{n_1},C_{n_1+1},\dots,C_{n_1+\eta}$, $C_\kappa\in \mi{GOrdCl}_{{\mc L}\cup \tilde{\mbb{W}}}$, $n_1+\eta>1$, is a deduction from $S$ by order hyperresolution
with an associated first-order language ${\mc L}_{n_1+\eta}={\mc L}_{n_1}\cup {\mc L}_\eta^2$ and $S_{n_1+\eta}\subseteq \mi{GOrdCl}_{{\mc L}_{n_1+\eta}}$ satisfying 
$\mi{atoms}(S_\eta^2)\cup \mi{tcons}(S_\eta^2)\cup \mi{qatoms}(S_\eta^2)\subseteq \mi{atoms}(S_{n_1+\eta})\cup \{\gz,\gu\}\cup \mi{tcons}(S_{n_1+\eta})\cup \mi{qatoms}(S_{n_1+\eta})$;
(\ref{eq8kk}) holds.

Case 2.2.3:
There exists $a^*\in \mi{atoms}(S_{\eta-1}^2)\cup \mi{qatoms}(S_{\eta-1}^2)$ such that $D_\eta$ is an order $\gz$-dichotomy resolvent of $a^*$
applying Rule (\cref{ceq4hr00}) with respect to $\eta-1$, ${\mc L}_{\eta-1}^2$, and $S_{\eta-1}^2$ satisfying 
$D_\eta=a^*\geql \gz\vee \gz\gle a^*$.
Then ${\mc L}_{n_1+\eta-1}={\mc L}_{n_1}\cup {\mc L}_{\eta-1}^2$;
${\mc L}_{n_1+\eta-1}$ is a reduct of ${\mc L}\cup \tilde{\mbb{W}}$;
$S_{n_1+\eta-1}\subseteq \mi{GOrdCl}_{{\mc L}_{n_1+\eta-1}}$,
$\mi{atoms}(S_{\eta-1}^2)\cup \mi{tcons}(S_{\eta-1}^2)\cup \mi{qatoms}(S_{\eta-1}^2)\subseteq \mi{atoms}(S_{n_1+\eta-1})\cup \{\gz,\gu\}\cup \mi{tcons}(S_{n_1+\eta-1})\cup \mi{qatoms}(S_{n_1+\eta-1})$,
$a^*\in \mi{atoms}(S_{\eta-1}^2)\cup \mi{qatoms}(S_{\eta-1}^2)\subseteq \mi{atoms}(S_{n_1+\eta-1})\cup \mi{qatoms}(S_{n_1+\eta-1})$,
${\mc L}_\eta^2={\mc L}_{\eta-1}^2$, 
$S_\eta^2=S_{\eta-1}^2\cup \{D_\eta\}\subseteq \mi{GOrdCl}_{{\mc L}_\eta^2}=\mi{GOrdCl}_{{\mc L}_{\eta-1}^2}\subseteq \mi{GOrdCl}_{{\mc L}_{n_1+\eta-1}}\subseteq \mi{GOrdCl}_{{\mc L}\cup \tilde{\mbb{W}}}$,
$n_1+\eta>n_1+\eta-1\geq 1$.
We put 
$C_{n_1+\eta}=D_\eta=a^*\geql \gz\vee \gz\gle a^*\in \mi{GOrdCl}_{{\mc L}_{n_1+\eta-1}}\subseteq \mi{GOrdCl}_{{\mc L}\cup \tilde{\mbb{W}}}$;
$C_{n_1+\eta}$ is an order $\gz$-dichotomy resolvent of $a^*$ applying Rule (\cref{ceq4hr00}) with respect to $n_1+\eta-1$, ${\mc L}_{n_1+\eta-1}$, and $S_{n_1+\eta-1}$;
${\mc L}_{n_1+\eta}={\mc L}_{n_1+\eta-1}$,
$S_{n_1+\eta}=S_{n_1+\eta-1}\cup \{C_{n_1+\eta}\}\subseteq \mi{GOrdCl}_{{\mc L}_{n_1+\eta}}=\mi{GOrdCl}_{{\mc L}_{n_1+\eta-1}}$.
Hence, ${\mc L}_{n_1+\eta}={\mc L}_{n_1+\eta-1}={\mc L}_{n_1}\cup {\mc L}_\eta^2={\mc L}_{n_1}\cup {\mc L}_{\eta-1}^2$,
$\mi{atoms}(S_{\eta-1}^2)\cup \mi{tcons}(S_{\eta-1}^2)\cup \mi{qatoms}(S_{\eta-1}^2)\subseteq \mi{atoms}(S_{n_1+\eta-1})\cup \{\gz,\gu\}\cup \mi{tcons}(S_{n_1+\eta-1})\cup \mi{qatoms}(S_{n_1+\eta-1})$,
$\mi{atoms}(S_\eta^2)\cup \mi{tcons}(S_\eta^2)\cup \mi{qatoms}(S_\eta^2)=
 \mi{atoms}(S_{\eta-1}^2\cup \{D_\eta\})\cup \mi{tcons}(S_{\eta-1}^2\cup \{D_\eta\})\cup \mi{qatoms}(S_{\eta-1}^2\cup \{D_\eta\})=
 \mi{atoms}(S_{\eta-1}^2)\cup \mi{atoms}(D_\eta)\cup \mi{tcons}(S_{\eta-1}^2)\cup \mi{tcons}(D_\eta)\cup \mi{qatoms}(S_{\eta-1}^2)\cup \mi{qatoms}(D_\eta)\subseteq
 \mi{atoms}(S_{n_1+\eta})\cup \{\gz,\gu\}\cup \mi{tcons}(S_{n_1+\eta})\cup \mi{qatoms}(S_{n_1+\eta})=
 \mi{atoms}(S_{n_1+\eta-1}\cup \{C_{n_1+\eta}\})\cup \{\gz,\gu\}\cup \mi{tcons}(S_{n_1+\eta-1}\cup \{C_{n_1+\eta}\})\cup \mi{qatoms}(S_{n_1+\eta-1}\cup \{C_{n_1+\eta}\})=
 \mi{atoms}(S_{n_1+\eta-1})\cup \mi{atoms}(C_{n_1+\eta})\cup \{\gz,\gu\}\cup \mi{tcons}(S_{n_1+\eta-1})\cup \mi{tcons}(C_{n_1+\eta})\cup \mi{qatoms}(S_{n_1+\eta-1})\cup \mi{qatoms}(C_{n_1+\eta})$;
$C_1,\dots,C_{n_1},C_{n_1+1},\dots,C_{n_1+\eta}$, $C_\kappa\in \mi{GOrdCl}_{{\mc L}\cup \tilde{\mbb{W}}}$, $n_1+\eta>1$, is a deduction from $S$ by order hyperresolution
with an associated first-order language ${\mc L}_{n_1+\eta}={\mc L}_{n_1}\cup {\mc L}_\eta^2$ and $S_{n_1+\eta}\subseteq \mi{GOrdCl}_{{\mc L}_{n_1+\eta}}$ satisfying 
$\mi{atoms}(S_\eta^2)\cup \mi{tcons}(S_\eta^2)\cup \mi{qatoms}(S_\eta^2)\subseteq \mi{atoms}(S_{n_1+\eta})\cup \{\gz,\gu\}\cup \mi{tcons}(S_{n_1+\eta})\cup \mi{qatoms}(S_{n_1+\eta})$;
(\ref{eq8kk}) holds.

Case 2.2.4:
There exists $a^*\in \mi{atoms}(S_{\eta-1}^2)\cup \mi{qatoms}(S_{\eta-1}^2)$ such that $D_\eta$ is an order $\gu$-dichotomy resolvent of $a^*$
applying Rule (\cref{ceq4hr000}) with respect to $\eta-1$, ${\mc L}_{\eta-1}^2$, and $S_{\eta-1}^2$ satisfying 
$D_\eta=a^*\gleq \gu$.
Then ${\mc L}_{n_1+\eta-1}={\mc L}_{n_1}\cup {\mc L}_{\eta-1}^2$;
${\mc L}_{n_1+\eta-1}$ is a reduct of ${\mc L}\cup \tilde{\mbb{W}}$;
$S_{n_1+\eta-1}\subseteq \mi{GOrdCl}_{{\mc L}_{n_1+\eta-1}}$,
$\mi{atoms}(S_{\eta-1}^2)\cup \mi{tcons}(S_{\eta-1}^2)\cup \mi{qatoms}(S_{\eta-1}^2)\subseteq \mi{atoms}(S_{n_1+\eta-1})\cup \{\gz,\gu\}\cup \mi{tcons}(S_{n_1+\eta-1})\cup \mi{qatoms}(S_{n_1+\eta-1})$,
$a^*\in \mi{atoms}(S_{\eta-1}^2)\cup \mi{qatoms}(S_{\eta-1}^2)\subseteq \mi{atoms}(S_{n_1+\eta-1})\cup \mi{qatoms}(S_{n_1+\eta-1})$,
${\mc L}_\eta^2={\mc L}_{\eta-1}^2$, 
$S_\eta^2=S_{\eta-1}^2\cup \{D_\eta\}\subseteq \mi{GOrdCl}_{{\mc L}_\eta^2}=\mi{GOrdCl}_{{\mc L}_{\eta-1}^2}\subseteq \mi{GOrdCl}_{{\mc L}_{n_1+\eta-1}}\subseteq \mi{GOrdCl}_{{\mc L}\cup \tilde{\mbb{W}}}$,
$n_1+\eta>n_1+\eta-1\geq 1$.
We put 
$C_{n_1+\eta}=D_\eta=a^*\gleq \gu\in \mi{GOrdCl}_{{\mc L}_{n_1+\eta-1}}\subseteq \mi{GOrdCl}_{{\mc L}\cup \tilde{\mbb{W}}}$;
$C_{n_1+\eta}$ is an order $\gu$-dichotomy resolvent of $a^*$ applying Rule (\cref{ceq4hr000}) with respect to $n_1+\eta-1$, ${\mc L}_{n_1+\eta-1}$, and $S_{n_1+\eta-1}$;
${\mc L}_{n_1+\eta}={\mc L}_{n_1+\eta-1}$,
$S_{n_1+\eta}=S_{n_1+\eta-1}\cup \{C_{n_1+\eta}\}\subseteq \mi{GOrdCl}_{{\mc L}_{n_1+\eta}}=\mi{GOrdCl}_{{\mc L}_{n_1+\eta-1}}$.
Hence, ${\mc L}_{n_1+\eta}={\mc L}_{n_1+\eta-1}={\mc L}_{n_1}\cup {\mc L}_\eta^2={\mc L}_{n_1}\cup {\mc L}_{\eta-1}^2$,
$\mi{atoms}(S_{\eta-1}^2)\cup \mi{tcons}(S_{\eta-1}^2)\cup \mi{qatoms}(S_{\eta-1}^2)\subseteq \mi{atoms}(S_{n_1+\eta-1})\cup \{\gz,\gu\}\cup \mi{tcons}(S_{n_1+\eta-1})\cup \mi{qatoms}(S_{n_1+\eta-1})$,
$\mi{atoms}(S_\eta^2)\cup \mi{tcons}(S_\eta^2)\cup \mi{qatoms}(S_\eta^2)=
 \mi{atoms}(S_{\eta-1}^2\cup \{D_\eta\})\cup \mi{tcons}(S_{\eta-1}^2\cup \{D_\eta\})\cup \mi{qatoms}(S_{\eta-1}^2\cup \{D_\eta\})=
 \mi{atoms}(S_{\eta-1}^2)\cup \mi{atoms}(D_\eta)\cup \mi{tcons}(S_{\eta-1}^2)\cup \mi{tcons}(D_\eta)\cup \mi{qatoms}(S_{\eta-1}^2)\cup \mi{qatoms}(D_\eta)\subseteq
 \mi{atoms}(S_{n_1+\eta})\cup \{\gz,\gu\}\cup \mi{tcons}(S_{n_1+\eta})\cup \mi{qatoms}(S_{n_1+\eta})=
 \mi{atoms}(S_{n_1+\eta-1}\cup \{C_{n_1+\eta}\})\cup \{\gz,\gu\}\cup \mi{tcons}(S_{n_1+\eta-1}\cup \{C_{n_1+\eta}\})\cup \mi{qatoms}(S_{n_1+\eta-1}\cup \{C_{n_1+\eta}\})=
 \mi{atoms}(S_{n_1+\eta-1})\cup \mi{atoms}(C_{n_1+\eta})\cup \{\gz,\gu\}\cup \mi{tcons}(S_{n_1+\eta-1})\cup \mi{tcons}(C_{n_1+\eta})\cup \mi{qatoms}(S_{n_1+\eta-1})\cup \mi{qatoms}(C_{n_1+\eta})$;
$C_1,\dots,C_{n_1},C_{n_1+1},\dots,C_{n_1+\eta}$, $C_\kappa\in \mi{GOrdCl}_{{\mc L}\cup \tilde{\mbb{W}}}$, $n_1+\eta>1$, is a deduction from $S$ by order hyperresolution
with an associated first-order language ${\mc L}_{n_1+\eta}={\mc L}_{n_1}\cup {\mc L}_\eta^2$ and $S_{n_1+\eta}\subseteq \mi{GOrdCl}_{{\mc L}_{n_1+\eta}}$ satisfying 
$\mi{atoms}(S_\eta^2)\cup \mi{tcons}(S_\eta^2)\cup \mi{qatoms}(S_\eta^2)\subseteq \mi{atoms}(S_{n_1+\eta})\cup \{\gz,\gu\}\cup \mi{tcons}(S_{n_1+\eta})\cup \mi{qatoms}(S_{n_1+\eta})$;
(\ref{eq8kk}) holds.

Case 2.2.5:
There exist $\varepsilon_1^*, \varepsilon_2^*\in \{\gu\}\cup \mi{GConj}_{\mi{atoms}(S_{\eta-1}^2)\cup (\mi{tcons}(S_{\eta-1}^2)\cap \overline{C}_{\mc L})\cup \mi{qatoms}(S_{\eta-1}^2)}^{{\mc L}_{\eta-1}^2}$,
$\{\varepsilon_1^*,\varepsilon_2^*\}\not\subseteq\linebreak[4] \mi{GConj}_{\mi{tcons}(S_{\eta-1}^2)\cap \overline{C}_{\mc L}}^{\mc L}$,
$(\mi{atoms}(\varepsilon_1^*)\cup \mi{tcons}(\varepsilon_1^*)\cup \mi{qatoms}(\varepsilon_1^*))\cap (\mi{atoms}(\varepsilon_2^*)\cup \mi{tcons}(\varepsilon_2^*)\cup \mi{qatoms}(\varepsilon_2^*))=\emptyset$, such that
$D_\eta$ is an order dichotomy resolvent of $\varepsilon_1^*$ and $\varepsilon_2^*$ applying Rule (\cref{ceq4hr0000}) with respect to $\eta-1$, ${\mc L}_{\eta-1}^2$, and $S_{\eta-1}^2$ satisfying 
$D_\eta=\varepsilon_1^*\gleq \varepsilon_2^*\vee \varepsilon_2^*\gle \varepsilon_1^*$.
Then ${\mc L}_{n_1+\eta-1}={\mc L}_{n_1}\cup {\mc L}_{\eta-1}^2$;
${\mc L}_{\eta-1}^2$ is an expansion of ${\mc L}$;
${\mc L}_{n_1+\eta-1}$ is an expansion of ${\mc L}$ and a reduct of ${\mc L}\cup \tilde{\mbb{W}}$;
$S_{n_1+\eta-1}\subseteq \mi{GOrdCl}_{{\mc L}_{n_1+\eta-1}}$,
$\mi{atoms}(S_{\eta-1}^2)\cup \mi{tcons}(S_{\eta-1}^2)\cup \mi{qatoms}(S_{\eta-1}^2)\subseteq \mi{atoms}(S_{n_1+\eta-1})\cup \{\gz,\gu\}\cup \mi{tcons}(S_{n_1+\eta-1})\cup \mi{qatoms}(S_{n_1+\eta-1})$,
$\mi{atoms}(S_{\eta-1}^2)\cup \mi{qatoms}(S_{\eta-1}^2)\subseteq \mi{atoms}(S_{n_1+\eta-1})\cup \mi{qatoms}(S_{n_1+\eta-1})$,
$\mi{tcons}(S_{\eta-1}^2)\subseteq \{\gz,\gu\}\cup \mi{tcons}(S_{n_1+\eta-1})$,
$\mi{tcons}(S_{\eta-1}^2)\cap \overline{C}_{\mc L}\subseteq \mi{tcons}(S_{n_1+\eta-1})\cap \overline{C}_{\mc L}=
                                                            (\{\gz,\gu\}\cup \mi{tcons}(S_{n_1+\eta-1}))\cap \overline{C}_{\mc L}=
                                                            (\{\gz,\gu\}\cap \overline{C}_{\mc L})\cup (\mi{tcons}(S_{n_1+\eta-1})\cap \overline{C}_{\mc L})$,
$\mi{atoms}(S_{\eta-1}^2)\cup (\mi{tcons}(S_{\eta-1}^2)\cap \overline{C}_{\mc L})\cup \mi{qatoms}(S_{\eta-1}^2)\subseteq
 \mi{atoms}(S_{n_1+\eta-1})\cup (\mi{tcons}(S_{n_1+\eta-1})\cap \overline{C}_{\mc L})\cup \mi{qatoms}(S_{n_1+\eta-1})$,
$\mi{GConj}_{\mi{atoms}(S_{\eta-1}^2)\cup (\mi{tcons}(S_{\eta-1}^2)\cap \overline{C}_{\mc L})\cup \mi{qatoms}(S_{\eta-1}^2)}^{{\mc L}_{\eta-1}^2}\subseteq\linebreak[4]
 \mi{GConj}_{\mi{atoms}(S_{n_1+\eta-1})\cup (\mi{tcons}(S_{n_1+\eta-1})\cap \overline{C}_{\mc L})\cup \mi{qatoms}(S_{n_1+\eta-1})}^{{\mc L}_{n_1+\eta-1}}$,
$\varepsilon_1^*, \varepsilon_2^*\in \{\gu\}\cup \mi{GConj}_{\mi{atoms}(S_{\eta-1}^2)\cup (\mi{tcons}(S_{\eta-1}^2)\cap \overline{C}_{\mc L})\cup \mi{qatoms}(S_{\eta-1}^2)}^{{\mc L}_{\eta-1}^2}\subseteq\linebreak[4]
                                     \{\gu\}\cup \mi{GConj}_{\mi{atoms}(S_{n_1+\eta-1})\cup (\mi{tcons}(S_{n_1+\eta-1})\cap \overline{C}_{\mc L})\cup \mi{qatoms}(S_{n_1+\eta-1})}^{{\mc L}_{n_1+\eta-1}}$;
for both $i$,
either $\varepsilon_i^*=\gu\not\in \mi{GConj}_{\mi{tcons}(S_{n_1+\eta-1})\cap \overline{C}_{\mc L}}^{\mc L}$;
or $\varepsilon_i^*\in \mi{GConj}_{\mi{atoms}(S_{\eta-1}^2)\cup (\mi{tcons}(S_{\eta-1}^2)\cap \overline{C}_{\mc L})\cup \mi{qatoms}(S_{\eta-1}^2)}^{{\mc L}_{\eta-1}^2}$,
$\mi{atoms}(\varepsilon_i^*)\cup \mi{tcons}(\varepsilon_i^*)\cup \mi{qatoms}(\varepsilon_i^*)\subseteq \mi{atoms}(S_{\eta-1}^2)\cup (\mi{tcons}(S_{\eta-1}^2)\cap \overline{C}_{\mc L})\cup \mi{qatoms}(S_{\eta-1}^2)$;
$\mi{tcons}(\varepsilon_i^*)\subseteq \mi{tcons}(S_{\eta-1}^2)\cap \overline{C}_{\mc L}$,
if $\varepsilon_i^*\in \mi{GConj}_{\mi{tcons}(S_{n_1+\eta-1})\cap \overline{C}_{\mc L}}^{\mc L}\subseteq\linebreak[4]
                       \mi{GConj}_{\mi{atoms}(S_{n_1+\eta-1})\cup (\mi{tcons}(S_{n_1+\eta-1})\cap \overline{C}_{\mc L})\cup \mi{qatoms}(S_{n_1+\eta-1})}^{{\mc L}_{n_1+\eta-1}}$,
$\mi{atoms}(\varepsilon_i^*)\cup \mi{tcons}(\varepsilon_i^*)\cup \mi{qatoms}(\varepsilon_i^*)\subseteq \mi{tcons}(S_{n_1+\eta-1})\cap \overline{C}_{\mc L}$,
$\mi{atoms}(\varepsilon_i^*)=\mi{qatoms}(\varepsilon_i^*)=\emptyset$,
$\mi{atoms}(\varepsilon_i^*)\cup \mi{tcons}(\varepsilon_i^*)\cup \mi{qatoms}(\varepsilon_i^*)=\mi{tcons}(\varepsilon_i^*)\subseteq \mi{tcons}(S_{\eta-1}^2)\cap \overline{C}_{\mc L}$,
$\varepsilon_i^*\in \mi{GConj}_{\mi{tcons}(S_{\eta-1}^2)\cap \overline{C}_{\mc L}}^{\mc L}\subseteq\linebreak[4]
                    \mi{GConj}_{\mi{atoms}(S_{\eta-1}^2)\cup (\mi{tcons}(S_{\eta-1}^2)\cap \overline{C}_{\mc L})\cup \mi{qatoms}(S_{\eta-1}^2)}^{{\mc L}_{\eta-1}^2}$;
$\{\varepsilon_1^*,\varepsilon_2^*\}\not\subseteq \mi{GConj}_{\mi{tcons}(S_{n_1+\eta-1})\cap \overline{C}_{\mc L}}^{\mc L}$,
${\mc L}_\eta^2={\mc L}_{\eta-1}^2$, 
$S_\eta^2=S_{\eta-1}^2\cup \{D_\eta\}\subseteq \mi{GOrdCl}_{{\mc L}_\eta^2}=\mi{GOrdCl}_{{\mc L}_{\eta-1}^2}\subseteq \mi{GOrdCl}_{{\mc L}_{n_1+\eta-1}}\subseteq \mi{GOrdCl}_{{\mc L}\cup \tilde{\mbb{W}}}$,
$n_1+\eta>n_1+\eta-1\geq 1$.
We put 
$C_{n_1+\eta}=D_\eta=\varepsilon_1^*\gleq \varepsilon_2^*\vee \varepsilon_2^*\gle \varepsilon_1^*\in \mi{GOrdCl}_{{\mc L}_{n_1+\eta-1}}\subseteq \mi{GOrdCl}_{{\mc L}\cup \tilde{\mbb{W}}}$;
$C_{n_1+\eta}$ is an order dichotomy resolvent of $\varepsilon_1^*$ and $\varepsilon_2^*$ applying Rule (\cref{ceq4hr0000}) with respect to $n_1+\eta-1$, ${\mc L}_{n_1+\eta-1}$, and $S_{n_1+\eta-1}$;
${\mc L}_{n_1+\eta}={\mc L}_{n_1+\eta-1}$,
$S_{n_1+\eta}=S_{n_1+\eta-1}\cup \{C_{n_1+\eta}\}\subseteq \mi{GOrdCl}_{{\mc L}_{n_1+\eta}}=\mi{GOrdCl}_{{\mc L}_{n_1+\eta-1}}$.
Hence, ${\mc L}_{n_1+\eta}={\mc L}_{n_1+\eta-1}={\mc L}_{n_1}\cup {\mc L}_\eta^2={\mc L}_{n_1}\cup {\mc L}_{\eta-1}^2$,
$\mi{atoms}(S_{\eta-1}^2)\cup \mi{tcons}(S_{\eta-1}^2)\cup \mi{qatoms}(S_{\eta-1}^2)\subseteq \mi{atoms}(S_{n_1+\eta-1})\cup \{\gz,\gu\}\cup \mi{tcons}(S_{n_1+\eta-1})\cup \mi{qatoms}(S_{n_1+\eta-1})$,
$\mi{atoms}(S_\eta^2)\cup \mi{tcons}(S_\eta^2)\cup \mi{qatoms}(S_\eta^2)=
 \mi{atoms}(S_{\eta-1}^2\cup \{D_\eta\})\cup \mi{tcons}(S_{\eta-1}^2\cup \{D_\eta\})\cup \mi{qatoms}(S_{\eta-1}^2\cup \{D_\eta\})=
 \mi{atoms}(S_{\eta-1}^2)\cup \mi{atoms}(D_\eta)\cup \mi{tcons}(S_{\eta-1}^2)\cup \mi{tcons}(D_\eta)\cup \mi{qatoms}(S_{\eta-1}^2)\cup \mi{qatoms}(D_\eta)\subseteq
 \mi{atoms}(S_{n_1+\eta})\cup \{\gz,\gu\}\cup \mi{tcons}(S_{n_1+\eta})\cup \mi{qatoms}(S_{n_1+\eta})=
 \mi{atoms}(S_{n_1+\eta-1}\cup \{C_{n_1+\eta}\})\cup \{\gz,\gu\}\cup \mi{tcons}(S_{n_1+\eta-1}\cup \{C_{n_1+\eta}\})\cup \mi{qatoms}(S_{n_1+\eta-1}\cup \{C_{n_1+\eta}\})=
 \mi{atoms}(S_{n_1+\eta-1})\cup \mi{atoms}(C_{n_1+\eta})\cup \{\gz,\gu\}\cup \mi{tcons}(S_{n_1+\eta-1})\cup \mi{tcons}(C_{n_1+\eta})\cup \mi{qatoms}(S_{n_1+\eta-1})\cup \mi{qatoms}(C_{n_1+\eta})$;
$C_1,\dots,C_{n_1},C_{n_1+1},\dots,C_{n_1+\eta}$, $C_\kappa\in \mi{GOrdCl}_{{\mc L}\cup \tilde{\mbb{W}}}$, $n_1+\eta>1$, is a deduction from $S$ by order hyperresolution
with an associated first-order language ${\mc L}_{n_1+\eta}={\mc L}_{n_1}\cup {\mc L}_\eta^2$ and $S_{n_1+\eta}\subseteq \mi{GOrdCl}_{{\mc L}_{n_1+\eta}}$ satisfying 
$\mi{atoms}(S_\eta^2)\cup \mi{tcons}(S_\eta^2)\cup \mi{qatoms}(S_\eta^2)\subseteq \mi{atoms}(S_{n_1+\eta})\cup \{\gz,\gu\}\cup \mi{tcons}(S_{n_1+\eta})\cup \mi{qatoms}(S_{n_1+\eta})$;
(\ref{eq8kk}) holds.

Case 2.2.6:
There exists $\forall x\, a\in \mi{qatoms}(S_{\eta-1}^2)$ such that $D_\eta$ is an order $\forall$-quantification resolvent of $\forall x\, a$
applying Rule (\cref{ceq4hr1}) with respect to $\eta-1$, ${\mc L}_{\eta-1}^2$, and $S_{\eta-1}^2$ satisfying that
$a\in \mi{Atom}_{{\mc L}_{\eta-1}^2}$;
there exist $t^*\in \mi{GTerm}_{{\mc L}_{\eta-1}^2}$, and $\gamma^*=x/t^*\in \mi{Subst}_{{\mc L}_{\eta-1}^2}$, $\mi{dom}(\gamma^*)=\mi{vars}(a)=\{x\}$;
$\gamma^*$ is applicable to $a$;
$D_\eta=\forall x\, a\gleq a\gamma^*$.
Then ${\mc L}_{n_1+\eta-1}={\mc L}_{n_1}\cup {\mc L}_{\eta-1}^2$;
${\mc L}_{n_1+\eta-1}$ is a reduct of ${\mc L}\cup \tilde{\mbb{W}}$;
$S_{n_1+\eta-1}\subseteq \mi{GOrdCl}_{{\mc L}_{n_1+\eta-1}}$,
$\mi{atoms}(S_{\eta-1}^2)\cup \mi{tcons}(S_{\eta-1}^2)\cup \mi{qatoms}(S_{\eta-1}^2)\subseteq \mi{atoms}(S_{n_1+\eta-1})\cup \{\gz,\gu\}\cup \mi{tcons}(S_{n_1+\eta-1})\cup \mi{qatoms}(S_{n_1+\eta-1})$,
$\forall x\, a\in \mi{qatoms}(S_{\eta-1}^2)\subseteq \mi{qatoms}(S_{n_1+\eta-1})$,
$a\in \mi{Atom}_{{\mc L}_{\eta-1}^2}\subseteq \mi{Atom}_{{\mc L}_{n_1+\eta-1}}$,
$t^*\in \mi{GTerm}_{{\mc L}_{\eta-1}^2}\subseteq \mi{GTerm}_{{\mc L}_{n_1+\eta-1}}$,
$\gamma^*=x/t^*\in \mi{Subst}_{{\mc L}_{n_1+\eta-1}}$,
${\mc L}_\eta^2={\mc L}_{\eta-1}^2$, 
$S_\eta^2=S_{\eta-1}^2\cup \{D_\eta\}\subseteq \mi{GOrdCl}_{{\mc L}_\eta^2}=\mi{GOrdCl}_{{\mc L}_{\eta-1}^2}\subseteq \mi{GOrdCl}_{{\mc L}_{n_1+\eta-1}}\subseteq \mi{GOrdCl}_{{\mc L}\cup \tilde{\mbb{W}}}$,
$n_1+\eta>n_1+\eta-1\geq 1$.
We put 
$C_{n_1+\eta}=D_\eta=\forall x\, a\gleq a\gamma^*\in \mi{GOrdCl}_{{\mc L}_{n_1+\eta-1}}\subseteq \mi{GOrdCl}_{{\mc L}\cup \tilde{\mbb{W}}}$;
$C_{n_1+\eta}$ is an order $\forall$-quantification resolvent of $\forall x\, a$ applying Rule (\cref{ceq4hr1}) with respect to $n_1+\eta-1$, ${\mc L}_{n_1+\eta-1}$, and $S_{n_1+\eta-1}$;
${\mc L}_{n_1+\eta}={\mc L}_{n_1+\eta-1}$,
$S_{n_1+\eta}=S_{n_1+\eta-1}\cup \{C_{n_1+\eta}\}\subseteq \mi{GOrdCl}_{{\mc L}_{n_1+\eta}}=\mi{GOrdCl}_{{\mc L}_{n_1+\eta-1}}$.
Hence, ${\mc L}_{n_1+\eta}={\mc L}_{n_1+\eta-1}={\mc L}_{n_1}\cup {\mc L}_\eta^2={\mc L}_{n_1}\cup {\mc L}_{\eta-1}^2$,
$\mi{atoms}(S_{\eta-1}^2)\cup \mi{tcons}(S_{\eta-1}^2)\cup \mi{qatoms}(S_{\eta-1}^2)\subseteq \mi{atoms}(S_{n_1+\eta-1})\cup \{\gz,\gu\}\cup \mi{tcons}(S_{n_1+\eta-1})\cup \mi{qatoms}(S_{n_1+\eta-1})$,
$\mi{atoms}(S_\eta^2)\cup \mi{tcons}(S_\eta^2)\cup \mi{qatoms}(S_\eta^2)=
 \mi{atoms}(S_{\eta-1}^2\cup \{D_\eta\})\cup \mi{tcons}(S_{\eta-1}^2\cup \{D_\eta\})\cup \mi{qatoms}(S_{\eta-1}^2\cup \{D_\eta\})=
 \mi{atoms}(S_{\eta-1}^2)\cup \mi{atoms}(D_\eta)\cup \mi{tcons}(S_{\eta-1}^2)\cup \mi{tcons}(D_\eta)\cup \mi{qatoms}(S_{\eta-1}^2)\cup \mi{qatoms}(D_\eta)\subseteq
 \mi{atoms}(S_{n_1+\eta})\cup \{\gz,\gu\}\cup \mi{tcons}(S_{n_1+\eta})\cup \mi{qatoms}(S_{n_1+\eta})=
 \mi{atoms}(S_{n_1+\eta-1}\cup \{C_{n_1+\eta}\})\cup \{\gz,\gu\}\cup \mi{tcons}(S_{n_1+\eta-1}\cup \{C_{n_1+\eta}\})\cup \mi{qatoms}(S_{n_1+\eta-1}\cup \{C_{n_1+\eta}\})=
 \mi{atoms}(S_{n_1+\eta-1})\cup \mi{atoms}(C_{n_1+\eta})\cup \{\gz,\gu\}\cup \mi{tcons}(S_{n_1+\eta-1})\cup \mi{tcons}(C_{n_1+\eta})\cup \mi{qatoms}(S_{n_1+\eta-1})\cup \mi{qatoms}(C_{n_1+\eta})$;
$C_1,\dots,C_{n_1},C_{n_1+1},\dots,C_{n_1+\eta}$, $C_\kappa\in \mi{GOrdCl}_{{\mc L}\cup \tilde{\mbb{W}}}$, $n_1+\eta>1$, is a deduction from $S$ by order hyperresolution
with an associated first-order language ${\mc L}_{n_1+\eta}={\mc L}_{n_1}\cup {\mc L}_\eta^2$ and $S_{n_1+\eta}\subseteq \mi{GOrdCl}_{{\mc L}_{n_1+\eta}}$ satisfying 
$\mi{atoms}(S_\eta^2)\cup \mi{tcons}(S_\eta^2)\cup \mi{qatoms}(S_\eta^2)\subseteq \mi{atoms}(S_{n_1+\eta})\cup \{\gz,\gu\}\cup \mi{tcons}(S_{n_1+\eta})\cup \mi{qatoms}(S_{n_1+\eta})$;
(\ref{eq8kk}) holds.

Case 2.2.7:
There exists $\exists x\, a\in \mi{qatoms}(S_{\eta-1}^2)$ such that $D_\eta$ is an order $\exists$-quantification resolvent of $\exists x\, a$
applying Rule (\cref{ceq4hr2}) with respect to $\eta-1$, ${\mc L}_{\eta-1}^2$, and $S_{\eta-1}^2$ satisfying that
$a\in \mi{Atom}_{{\mc L}_{\eta-1}^2}$;
there exist $t^*\in \mi{GTerm}_{{\mc L}_{\eta-1}^2}$, and $\gamma^*=x/t^*\in \mi{Subst}_{{\mc L}_{\eta-1}^2}$, $\mi{dom}(\gamma^*)=\mi{vars}(a)=\{x\}$;
$\gamma^*$ is applicable to $a$;
$D_\eta=a\gamma^*\gleq \exists x\, a$.
Then ${\mc L}_{n_1+\eta-1}={\mc L}_{n_1}\cup {\mc L}_{\eta-1}^2$;
${\mc L}_{n_1+\eta-1}$ is a reduct of ${\mc L}\cup \tilde{\mbb{W}}$;
$S_{n_1+\eta-1}\subseteq \mi{GOrdCl}_{{\mc L}_{n_1+\eta-1}}$,
$\mi{atoms}(S_{\eta-1}^2)\cup \mi{tcons}(S_{\eta-1}^2)\cup \mi{qatoms}(S_{\eta-1}^2)\subseteq \mi{atoms}(S_{n_1+\eta-1})\cup \{\gz,\gu\}\cup \mi{tcons}(S_{n_1+\eta-1})\cup \mi{qatoms}(S_{n_1+\eta-1})$,
$\exists x\, a\in \mi{qatoms}(S_{\eta-1}^2)\subseteq \mi{qatoms}(S_{n_1+\eta-1})$,
$a\in \mi{Atom}_{{\mc L}_{\eta-1}^2}\subseteq \mi{Atom}_{{\mc L}_{n_1+\eta-1}}$,
$t^*\in \mi{GTerm}_{{\mc L}_{\eta-1}^2}\subseteq \mi{GTerm}_{{\mc L}_{n_1+\eta-1}}$,
$\gamma^*=x/t^*\in \mi{Subst}_{{\mc L}_{n_1+\eta-1}}$,
${\mc L}_\eta^2={\mc L}_{\eta-1}^2$, 
$S_\eta^2=S_{\eta-1}^2\cup \{D_\eta\}\subseteq \mi{GOrdCl}_{{\mc L}_\eta^2}=\mi{GOrdCl}_{{\mc L}_{\eta-1}^2}\subseteq \mi{GOrdCl}_{{\mc L}_{n_1+\eta-1}}\subseteq \mi{GOrdCl}_{{\mc L}\cup \tilde{\mbb{W}}}$,
$n_1+\eta>n_1+\eta-1\geq 1$.
We put 
$C_{n_1+\eta}=D_\eta=a\gamma^*\gleq \exists x\, a\in \mi{GOrdCl}_{{\mc L}_{n_1+\eta-1}}\subseteq \mi{GOrdCl}_{{\mc L}\cup \tilde{\mbb{W}}}$;
$C_{n_1+\eta}$ is an order $\exists$-quantification resolvent of $\exists x\, a$ applying Rule (\cref{ceq4hr2}) with respect to $n_1+\eta-1$, ${\mc L}_{n_1+\eta-1}$, and $S_{n_1+\eta-1}$;
${\mc L}_{n_1+\eta}={\mc L}_{n_1+\eta-1}$,
$S_{n_1+\eta}=S_{n_1+\eta-1}\cup \{C_{n_1+\eta}\}\subseteq \mi{GOrdCl}_{{\mc L}_{n_1+\eta}}=\mi{GOrdCl}_{{\mc L}_{n_1+\eta-1}}$.
Hence, ${\mc L}_{n_1+\eta}={\mc L}_{n_1+\eta-1}={\mc L}_{n_1}\cup {\mc L}_\eta^2={\mc L}_{n_1}\cup {\mc L}_{\eta-1}^2$,
$\mi{atoms}(S_{\eta-1}^2)\cup \mi{tcons}(S_{\eta-1}^2)\cup \mi{qatoms}(S_{\eta-1}^2)\subseteq \mi{atoms}(S_{n_1+\eta-1})\cup \{\gz,\gu\}\cup \mi{tcons}(S_{n_1+\eta-1})\cup \mi{qatoms}(S_{n_1+\eta-1})$,
$\mi{atoms}(S_\eta^2)\cup \mi{tcons}(S_\eta^2)\cup \mi{qatoms}(S_\eta^2)=
 \mi{atoms}(S_{\eta-1}^2\cup \{D_\eta\})\cup \mi{tcons}(S_{\eta-1}^2\cup \{D_\eta\})\cup \mi{qatoms}(S_{\eta-1}^2\cup \{D_\eta\})=
 \mi{atoms}(S_{\eta-1}^2)\cup \mi{atoms}(D_\eta)\cup \mi{tcons}(S_{\eta-1}^2)\cup \mi{tcons}(D_\eta)\cup \mi{qatoms}(S_{\eta-1}^2)\cup \mi{qatoms}(D_\eta)\subseteq
 \mi{atoms}(S_{n_1+\eta})\cup \{\gz,\gu\}\cup \mi{tcons}(S_{n_1+\eta})\cup \mi{qatoms}(S_{n_1+\eta})=
 \mi{atoms}(S_{n_1+\eta-1}\cup \{C_{n_1+\eta}\})\cup \{\gz,\gu\}\cup \mi{tcons}(S_{n_1+\eta-1}\cup \{C_{n_1+\eta}\})\cup \mi{qatoms}(S_{n_1+\eta-1}\cup \{C_{n_1+\eta}\})=
 \mi{atoms}(S_{n_1+\eta-1})\cup \mi{atoms}(C_{n_1+\eta})\cup \{\gz,\gu\}\cup \mi{tcons}(S_{n_1+\eta-1})\cup \mi{tcons}(C_{n_1+\eta})\cup \mi{qatoms}(S_{n_1+\eta-1})\cup \mi{qatoms}(C_{n_1+\eta})$;
$C_1,\dots,C_{n_1},C_{n_1+1},\dots,C_{n_1+\eta}$, $C_\kappa\in \mi{GOrdCl}_{{\mc L}\cup \tilde{\mbb{W}}}$, $n_1+\eta>1$, is a deduction from $S$ by order hyperresolution
with an associated first-order language ${\mc L}_{n_1+\eta}={\mc L}_{n_1}\cup {\mc L}_\eta^2$ and $S_{n_1+\eta}\subseteq \mi{GOrdCl}_{{\mc L}_{n_1+\eta}}$ satisfying 
$\mi{atoms}(S_\eta^2)\cup \mi{tcons}(S_\eta^2)\cup \mi{qatoms}(S_\eta^2)\subseteq \mi{atoms}(S_{n_1+\eta})\cup \{\gz,\gu\}\cup \mi{tcons}(S_{n_1+\eta})\cup \mi{qatoms}(S_{n_1+\eta})$;
(\ref{eq8kk}) holds.

Case 2.2.8:
There exist $\forall x\, a\in \mi{qatoms}(S_{\eta-1}^2)$, $b^*\in \mi{atoms}(S_{\eta-1}^2)\cup \{\gu\}\cup (\mi{tcons}(S_{\eta-1}^2)\cap \overline{C}_{\mc L})\cup \mi{qatoms}(S_{\eta-1}^2)$, 
$r^*\in \mbb{Q}^+$, $\forall x\, a\neq (b^*)^{r^*}$, such that $D_\eta$ is an order $\forall$-witnessing resolvent of $\forall x\, a$ and $(b^*)^{r^*}$
applying Rule (\cref{ceq4hr3}) with respect to $\eta-1$, ${\mc L}_{\eta-1}^2$, and $S_{\eta-1}^2$ satisfying that
$a\in \mi{Atom}_{{\mc L}_{\eta-1}^2}$,
$\tilde{w}_{(\pi_1^{-1}(\forall x\, a),\pi_2^{-1}((b^*)^{r^*}))}\in \tilde{\mbb{W}}$, 
$\tilde{w}_{(\pi_1^{-1}(\forall x\, a),\pi_2^{-1}((b^*)^{r^*}))}\in \mi{GTerm}_{{\mc L}_{\eta-1}^2\cup \{\tilde{w}_{(\pi_1^{-1}(\forall x\, a),\pi_2^{-1}((b^*)^{r^*}))}\}}$, 
$\gamma^*=x/\tilde{w}_{(\pi_1^{-1}(\forall x\, a),\pi_2^{-1}((b^*)^{r^*}))}\in \mi{Subst}_{{\mc L}_{\eta-1}^2\cup \{\tilde{w}_{(\pi_1^{-1}(\forall x\, a),\pi_2^{-1}((b^*)^{r^*}))}\}}$, 
$\mi{dom}(\gamma^*)=\mi{vars}(a)=\{x\}$;
$\gamma^*$ is applicable to $a$;
$D_\eta=a\gamma^*\gle (b^*)^{r^*}\vee (b^*)^{r^*}\gleq \forall x\, a$.
Then ${\mc L}_{n_1+\eta-1}={\mc L}_{n_1}\cup {\mc L}_{\eta-1}^2$;
${\mc L}_{n_1+\eta-1}$ is a reduct of ${\mc L}\cup \tilde{\mbb{W}}$;
$S_{n_1+\eta-1}\subseteq \mi{GOrdCl}_{{\mc L}_{n_1+\eta-1}}$,
$\mi{atoms}(S_{\eta-1}^2)\cup \mi{tcons}(S_{\eta-1}^2)\cup \mi{qatoms}(S_{\eta-1}^2)\subseteq \mi{atoms}(S_{n_1+\eta-1})\cup \{\gz,\gu\}\cup \mi{tcons}(S_{n_1+\eta-1})\cup \mi{qatoms}(S_{n_1+\eta-1})$,
$\forall x\, a\in \mi{qatoms}(S_{\eta-1}^2)\subseteq \mi{qatoms}(S_{n_1+\eta-1})\subseteq \mi{GQAtom}_{{\mc L}_{n_1+\eta-1}}\subseteq \mi{GQAtom}_{{\mc L}\cup \tilde{\mbb{W}}}$,
$a\in \mi{Atom}_{{\mc L}_{\eta-1}^2}\subseteq \mi{Atom}_{{\mc L}_{n_1+\eta-1}}$,
$\mi{atoms}(S_{\eta-1}^2)\subseteq \mi{atoms}(S_{n_1+\eta-1})$,
$\mi{tcons}(S_{\eta-1}^2)\subseteq \{\gz,\gu\}\cup \mi{tcons}(S_{n_1+\eta-1})$,
$\mi{tcons}(S_{\eta-1}^2)\cap \overline{C}_{\mc L}\subseteq \mi{tcons}(S_{n_1+\eta-1})\cap \overline{C}_{\mc L}=
                                                            (\{\gz,\gu\}\cup \mi{tcons}(S_{n_1+\eta-1}))\cap \overline{C}_{\mc L}=
                                                            (\{\gz,\gu\}\cap \overline{C}_{\mc L})\cup (\mi{tcons}(S_{n_1+\eta-1})\cap \overline{C}_{\mc L})$,
$b^*\in \mi{atoms}(S_{\eta-1}^2)\cup \{\gu\}\cup (\mi{tcons}(S_{\eta-1}^2)\cap \overline{C}_{\mc L})\cup \mi{qatoms}(S_{\eta-1}^2)\subseteq 
        \mi{atoms}(S_{n_1+\eta-1})\cup \{\gu\}\cup (\mi{tcons}(S_{n_1+\eta-1})\cap \overline{C}_{\mc L})\cup \mi{qatoms}(S_{n_1+\eta-1})\subseteq
        \mi{GAtom}_{{\mc L}_{n_1+\eta-1}}\cup \{\gu\}\cup \overline{C}_{\mc L}\cup \mi{GQAtom}_{{\mc L}_{n_1+\eta-1}}\subseteq
        \mi{GAtom}_{{\mc L}\cup \tilde{\mbb{W}}}\cup \{\gu\}\cup \overline{C}_{\mc L}\cup \mi{GQAtom}_{{\mc L}\cup \tilde{\mbb{W}}}$,
$(b^*)^{r^*}\in \{\gu\}\cup \mi{GPow}_{{\mc L}\cup \tilde{\mbb{W}}}$,
$\tilde{w}_{(\pi_1^{-1}(\forall x\, a),\pi_2^{-1}((b^*)^{r^*}))}\in \mi{GTerm}_{{\mc L}_{\eta-1}^2\cup \{\tilde{w}_{(\pi_1^{-1}(\forall x\, a),\pi_2^{-1}((b^*)^{r^*}))}\}}\subseteq
                                                                    \mi{GTerm}_{{\mc L}_{n_1+\eta-1}\cup \{\tilde{w}_{(\pi_1^{-1}(\forall x\, a),\pi_2^{-1}((b^*)^{r^*}))}\}}$,
$\gamma^*=x/\tilde{w}_{(\pi_1^{-1}(\forall x\, a),\pi_2^{-1}((b^*)^{r^*}))}\in \mi{Subst}_{{\mc L}_{n_1+\eta-1}\cup \{\tilde{w}_{(\pi_1^{-1}(\forall x\, a),\pi_2^{-1}((b^*)^{r^*}))}\}}$,
${\mc L}_\eta^2={\mc L}_{\eta-1}^2\cup \{\tilde{w}_{(\pi_1^{-1}(\forall x\, a),\pi_2^{-1}((b^*)^{r^*}))}\}$, 
$S_\eta^2=S_{\eta-1}^2\cup \{D_\eta\}\subseteq \mi{GOrdCl}_{{\mc L}_\eta^2}=\mi{GOrdCl}_{{\mc L}_{\eta-1}^2\cup \{\tilde{w}_{(\pi_1^{-1}(\forall x\, a),\pi_2^{-1}((b^*)^{r^*}))}\}}\subseteq 
                                               \mi{GOrdCl}_{{\mc L}_{n_1+\eta-1}\cup \{\tilde{w}_{(\pi_1^{-1}(\forall x\, a),\pi_2^{-1}((b^*)^{r^*}))}\}}\subseteq \mi{GOrdCl}_{{\mc L}\cup \tilde{\mbb{W}}}$,
$n_1+\eta>n_1+\eta-1\geq 1$.
We put 
$C_{n_1+\eta}=D_\eta=a\gamma^*\gle (b^*)^{r^*}\vee (b^*)^{r^*}\gleq \forall x\, a\in \mi{GOrdCl}_{{\mc L}_{n_1+\eta-1}\cup \{\tilde{w}_{(\pi_1^{-1}(\forall x\, a),\pi_2^{-1}((b^*)^{r^*}))}\}}\subseteq \mi{GOrdCl}_{{\mc L}\cup \tilde{\mbb{W}}}$;
$C_{n_1+\eta}$ is an order $\forall$-witnessing resolvent of $\forall x\, a$ and $(b^*)^{r^*}$ applying Rule (\cref{ceq4hr3}) with respect to $n_1+\eta-1$, ${\mc L}_{n_1+\eta-1}$, and $S_{n_1+\eta-1}$;
${\mc L}_{n_1+\eta}={\mc L}_{n_1+\eta-1}\cup \{\tilde{w}_{(\pi_1^{-1}(\forall x\, a),\pi_2^{-1}((b^*)^{r^*}))}\}$,
$S_{n_1+\eta}=S_{n_1+\eta-1}\cup \{C_{n_1+\eta}\}\subseteq \mi{GOrdCl}_{{\mc L}_{n_1+\eta}}=\mi{GOrdCl}_{{\mc L}_{n_1+\eta-1}\cup \{\tilde{w}_{(\pi_1^{-1}(\forall x\, a),\pi_2^{-1}((b^*)^{r^*}))}\}}$.
Hence, ${\mc L}_{n_1+\eta}={\mc L}_{n_1+\eta-1}\cup \{\tilde{w}_{(\pi_1^{-1}(\forall x\, a),\pi_2^{-1}((b^*)^{r^*}))}\}=
                           {\mc L}_{n_1}\cup {\mc L}_\eta^2={\mc L}_{n_1}\cup {\mc L}_{\eta-1}^2\cup \{\tilde{w}_{(\pi_1^{-1}(\forall x\, a),\pi_2^{-1}((b^*)^{r^*}))}\}$,
$\mi{atoms}(S_{\eta-1}^2)\cup \mi{tcons}(S_{\eta-1}^2)\cup \mi{qatoms}(S_{\eta-1}^2)\subseteq \mi{atoms}(S_{n_1+\eta-1})\cup \{\gz,\gu\}\cup \mi{tcons}(S_{n_1+\eta-1})\cup \mi{qatoms}(S_{n_1+\eta-1})$,
$\mi{atoms}(S_\eta^2)\cup \mi{tcons}(S_\eta^2)\cup \mi{qatoms}(S_\eta^2)=
 \mi{atoms}(S_{\eta-1}^2\cup \{D_\eta\})\cup \mi{tcons}(S_{\eta-1}^2\cup \{D_\eta\})\cup \mi{qatoms}(S_{\eta-1}^2\cup \{D_\eta\})=
 \mi{atoms}(S_{\eta-1}^2)\cup \mi{atoms}(D_\eta)\cup \mi{tcons}(S_{\eta-1}^2)\cup \mi{tcons}(D_\eta)\cup \mi{qatoms}(S_{\eta-1}^2)\cup \mi{qatoms}(D_\eta)\subseteq
 \mi{atoms}(S_{n_1+\eta})\cup \{\gz,\gu\}\cup \mi{tcons}(S_{n_1+\eta})\cup \mi{qatoms}(S_{n_1+\eta})=
 \mi{atoms}(S_{n_1+\eta-1}\cup \{C_{n_1+\eta}\})\cup \{\gz,\gu\}\cup \mi{tcons}(S_{n_1+\eta-1}\cup \{C_{n_1+\eta}\})\cup \mi{qatoms}(S_{n_1+\eta-1}\cup \{C_{n_1+\eta}\})=
 \mi{atoms}(S_{n_1+\eta-1})\cup \mi{atoms}(C_{n_1+\eta})\cup \{\gz,\gu\}\cup \mi{tcons}(S_{n_1+\eta-1})\cup \mi{tcons}(C_{n_1+\eta})\cup \mi{qatoms}(S_{n_1+\eta-1})\cup \mi{qatoms}(C_{n_1+\eta})$;
$C_1,\dots,C_{n_1},C_{n_1+1},\dots,C_{n_1+\eta}$, $C_\kappa\in \mi{GOrdCl}_{{\mc L}\cup \tilde{\mbb{W}}}$, $n_1+\eta>1$, is a deduction from $S$ by order hyperresolution
with an associated first-order language ${\mc L}_{n_1+\eta}={\mc L}_{n_1}\cup {\mc L}_\eta^2$ and $S_{n_1+\eta}\subseteq \mi{GOrdCl}_{{\mc L}_{n_1+\eta}}$ satisfying 
$\mi{atoms}(S_\eta^2)\cup \mi{tcons}(S_\eta^2)\cup \mi{qatoms}(S_\eta^2)\subseteq \mi{atoms}(S_{n_1+\eta})\cup \{\gz,\gu\}\cup \mi{tcons}(S_{n_1+\eta})\cup \mi{qatoms}(S_{n_1+\eta})$;
(\ref{eq8kk}) holds.

Case 2.2.9:
There exist $\exists x\, a\in \mi{qatoms}(S_{\eta-1}^2)$, $b^*\in \mi{atoms}(S_{\eta-1}^2)\cup \{\gz\}\cup (\mi{tcons}(S_{\eta-1}^2)\cap \overline{C}_{\mc L})\cup \mi{qatoms}(S_{\eta-1}^2)$, 
$r^*\in \mbb{Q}^+$, $\exists x\, a\neq (b^*)^{r^*}$, such that $D_\eta$ is an order $\exists$-witnessing resolvent of $\exists x\, a$ and $(b^*)^{r^*}$
applying Rule (\cref{ceq4hr4}) with respect to $\eta-1$, ${\mc L}_{\eta-1}^2$, and $S_{\eta-1}^2$ satisfying that
$a\in \mi{Atom}_{{\mc L}_{\eta-1}^2}$,
$\tilde{w}_{(\pi_1^{-1}(\exists x\, a),\pi_2^{-1}((b^*)^{r^*}))}\in \tilde{\mbb{W}}$, 
$\tilde{w}_{(\pi_1^{-1}(\exists x\, a),\pi_2^{-1}((b^*)^{r^*}))}\in \mi{GTerm}_{{\mc L}_{\eta-1}^2\cup \{\tilde{w}_{(\pi_1^{-1}(\exists x\, a),\pi_2^{-1}((b^*)^{r^*}))}\}}$, 
$\gamma^*=x/\tilde{w}_{(\pi_1^{-1}(\exists x\, a),\pi_2^{-1}((b^*)^{r^*}))}\in \mi{Subst}_{{\mc L}_{\eta-1}^2\cup \{\tilde{w}_{(\pi_1^{-1}(\exists x\, a),\pi_2^{-1}((b^*)^{r^*}))}\}}$, 
$\mi{dom}(\gamma^*)=\mi{vars}(a)=\{x\}$;
$\gamma^*$ is applicable to $a$;
$D_\eta=\exists x\, a\gleq (b^*)^{r^*}\vee (b^*)^{r^*}\gle a\gamma^*$.
Then ${\mc L}_{n_1+\eta-1}={\mc L}_{n_1}\cup {\mc L}_{\eta-1}^2$;
${\mc L}_{n_1+\eta-1}$ is a reduct of ${\mc L}\cup \tilde{\mbb{W}}$;
$S_{n_1+\eta-1}\subseteq \mi{GOrdCl}_{{\mc L}_{n_1+\eta-1}}$,
$\mi{atoms}(S_{\eta-1}^2)\cup \mi{tcons}(S_{\eta-1}^2)\cup \mi{qatoms}(S_{\eta-1}^2)\subseteq \mi{atoms}(S_{n_1+\eta-1})\cup \{\gz,\gu\}\cup \mi{tcons}(S_{n_1+\eta-1})\cup \mi{qatoms}(S_{n_1+\eta-1})$,
$\exists x\, a\in \mi{qatoms}(S_{\eta-1}^2)\subseteq \mi{qatoms}(S_{n_1+\eta-1})\subseteq \mi{GQAtom}_{{\mc L}_{n_1+\eta-1}}\subseteq \mi{GQAtom}_{{\mc L}\cup \tilde{\mbb{W}}}$,
$a\in \mi{Atom}_{{\mc L}_{\eta-1}^2}\subseteq \mi{Atom}_{{\mc L}_{n_1+\eta-1}}$,
$\mi{atoms}(S_{\eta-1}^2)\subseteq \mi{atoms}(S_{n_1+\eta-1})$,
$\mi{tcons}(S_{\eta-1}^2)\subseteq \{\gz,\gu\}\cup \mi{tcons}(S_{n_1+\eta-1})$,
$\mi{tcons}(S_{\eta-1}^2)\cap \overline{C}_{\mc L}\subseteq \mi{tcons}(S_{n_1+\eta-1})\cap \overline{C}_{\mc L}=
                                                            (\{\gz,\gu\}\cup \mi{tcons}(S_{n_1+\eta-1}))\cap \overline{C}_{\mc L}=
                                                            (\{\gz,\gu\}\cap \overline{C}_{\mc L})\cup (\mi{tcons}(S_{n_1+\eta-1})\cap \overline{C}_{\mc L})$,
$b^*\in \mi{atoms}(S_{\eta-1}^2)\cup \{\gz\}\cup (\mi{tcons}(S_{\eta-1}^2)\cap \overline{C}_{\mc L})\cup \mi{qatoms}(S_{\eta-1}^2)\subseteq 
        \mi{atoms}(S_{n_1+\eta-1})\cup \{\gz\}\cup (\mi{tcons}(S_{n_1+\eta-1})\cap \overline{C}_{\mc L})\cup \mi{qatoms}(S_{n_1+\eta-1})\subseteq
        \mi{GAtom}_{{\mc L}_{n_1+\eta-1}}\cup \{\gz\}\cup \overline{C}_{\mc L}\cup \mi{GQAtom}_{{\mc L}_{n_1+\eta-1}}\subseteq
        \mi{GAtom}_{{\mc L}\cup \tilde{\mbb{W}}}\cup \{\gz\}\cup \overline{C}_{\mc L}\cup \mi{GQAtom}_{{\mc L}\cup \tilde{\mbb{W}}}$,
$(b^*)^{r^*}\in \{\gz\}\cup \mi{GPow}_{{\mc L}\cup \tilde{\mbb{W}}}$,
$\tilde{w}_{(\pi_1^{-1}(\exists x\, a),\pi_2^{-1}((b^*)^{r^*}))}\in \mi{GTerm}_{{\mc L}_{\eta-1}^2\cup \{\tilde{w}_{(\pi_1^{-1}(\exists x\, a),\pi_2^{-1}((b^*)^{r^*}))}\}}\subseteq
                                                                    \mi{GTerm}_{{\mc L}_{n_1+\eta-1}\cup \{\tilde{w}_{(\pi_1^{-1}(\exists x\, a),\pi_2^{-1}((b^*)^{r^*}))}\}}$,
$\gamma^*=x/\tilde{w}_{(\pi_1^{-1}(\exists x\, a),\pi_2^{-1}((b^*)^{r^*}))}\in \mi{Subst}_{{\mc L}_{n_1+\eta-1}\cup \{\tilde{w}_{(\pi_1^{-1}(\exists x\, a),\pi_2^{-1}((b^*)^{r^*}))}\}}$,
${\mc L}_\eta^2={\mc L}_{\eta-1}^2\cup \{\tilde{w}_{(\pi_1^{-1}(\exists x\, a),\pi_2^{-1}((b^*)^{r^*}))}\}$, 
$S_\eta^2=S_{\eta-1}^2\cup \{D_\eta\}\subseteq \mi{GOrdCl}_{{\mc L}_\eta^2}=\mi{GOrdCl}_{{\mc L}_{\eta-1}^2\cup \{\tilde{w}_{(\pi_1^{-1}(\exists x\, a),\pi_2^{-1}((b^*)^{r^*}))}\}}\subseteq 
                                               \mi{GOrdCl}_{{\mc L}_{n_1+\eta-1}\cup \{\tilde{w}_{(\pi_1^{-1}(\exists x\, a),\pi_2^{-1}((b^*)^{r^*}))}\}}\subseteq \mi{GOrdCl}_{{\mc L}\cup \tilde{\mbb{W}}}$,
$n_1+\eta>n_1+\eta-1\geq 1$.
We put 
$C_{n_1+\eta}=D_\eta=\exists x\, a\gleq (b^*)^{r^*}\vee (b^*)^{r^*}\gle a\gamma^*\in \mi{GOrdCl}_{{\mc L}_{n_1+\eta-1}\cup \{\tilde{w}_{(\pi_1^{-1}(\exists x\, a),\pi_2^{-1}((b^*)^{r^*}))}\}}\subseteq \mi{GOrdCl}_{{\mc L}\cup \tilde{\mbb{W}}}$;
$C_{n_1+\eta}$ is an order $\exists$-witnessing resolvent of $\exists x\, a$ and $(b^*)^{r^*}$ applying Rule (\cref{ceq4hr4}) with respect to $n_1+\eta-1$, ${\mc L}_{n_1+\eta-1}$, and $S_{n_1+\eta-1}$;
${\mc L}_{n_1+\eta}={\mc L}_{n_1+\eta-1}\cup \{\tilde{w}_{(\pi_1^{-1}(\exists x\, a),\pi_2^{-1}((b^*)^{r^*}))}\}$,
$S_{n_1+\eta}=S_{n_1+\eta-1}\cup \{C_{n_1+\eta}\}\subseteq \mi{GOrdCl}_{{\mc L}_{n_1+\eta}}=\mi{GOrdCl}_{{\mc L}_{n_1+\eta-1}\cup \{\tilde{w}_{(\pi_1^{-1}(\exists x\, a),\pi_2^{-1}((b^*)^{r^*}))}\}}$.
Hence, ${\mc L}_{n_1+\eta}={\mc L}_{n_1+\eta-1}\cup \{\tilde{w}_{(\pi_1^{-1}(\exists x\, a),\pi_2^{-1}((b^*)^{r^*}))}\}=
                           {\mc L}_{n_1}\cup {\mc L}_\eta^2={\mc L}_{n_1}\cup {\mc L}_{\eta-1}^2\cup \{\tilde{w}_{(\pi_1^{-1}(\exists x\, a),\pi_2^{-1}((b^*)^{r^*}))}\}$,
$\mi{atoms}(S_{\eta-1}^2)\cup \mi{tcons}(S_{\eta-1}^2)\cup \mi{qatoms}(S_{\eta-1}^2)\subseteq \mi{atoms}(S_{n_1+\eta-1})\cup \{\gz,\gu\}\cup \mi{tcons}(S_{n_1+\eta-1})\cup \mi{qatoms}(S_{n_1+\eta-1})$,
$\mi{atoms}(S_\eta^2)\cup \mi{tcons}(S_\eta^2)\cup \mi{qatoms}(S_\eta^2)=
 \mi{atoms}(S_{\eta-1}^2\cup \{D_\eta\})\cup \mi{tcons}(S_{\eta-1}^2\cup \{D_\eta\})\cup \mi{qatoms}(S_{\eta-1}^2\cup \{D_\eta\})=
 \mi{atoms}(S_{\eta-1}^2)\cup \mi{atoms}(D_\eta)\cup \mi{tcons}(S_{\eta-1}^2)\cup \mi{tcons}(D_\eta)\cup \mi{qatoms}(S_{\eta-1}^2)\cup \mi{qatoms}(D_\eta)\subseteq
 \mi{atoms}(S_{n_1+\eta})\cup \{\gz,\gu\}\cup \mi{tcons}(S_{n_1+\eta})\cup \mi{qatoms}(S_{n_1+\eta})=
 \mi{atoms}(S_{n_1+\eta-1}\cup \{C_{n_1+\eta}\})\cup \{\gz,\gu\}\cup \mi{tcons}(S_{n_1+\eta-1}\cup \{C_{n_1+\eta}\})\cup \mi{qatoms}(S_{n_1+\eta-1}\cup \{C_{n_1+\eta}\})=
 \mi{atoms}(S_{n_1+\eta-1})\cup \mi{atoms}(C_{n_1+\eta})\cup \{\gz,\gu\}\cup \mi{tcons}(S_{n_1+\eta-1})\cup \mi{tcons}(C_{n_1+\eta})\cup \mi{qatoms}(S_{n_1+\eta-1})\cup \mi{qatoms}(C_{n_1+\eta})$;
$C_1,\dots,C_{n_1},C_{n_1+1},\dots,C_{n_1+\eta}$, $C_\kappa\in \mi{GOrdCl}_{{\mc L}\cup \tilde{\mbb{W}}}$, $n_1+\eta>1$, is a deduction from $S$ by order hyperresolution
with an associated first-order language ${\mc L}_{n_1+\eta}={\mc L}_{n_1}\cup {\mc L}_\eta^2$ and $S_{n_1+\eta}\subseteq \mi{GOrdCl}_{{\mc L}_{n_1+\eta}}$ satisfying 
$\mi{atoms}(S_\eta^2)\cup \mi{tcons}(S_\eta^2)\cup \mi{qatoms}(S_\eta^2)\subseteq \mi{atoms}(S_{n_1+\eta})\cup \{\gz,\gu\}\cup \mi{tcons}(S_{n_1+\eta})\cup \mi{qatoms}(S_{n_1+\eta})$;
(\ref{eq8kk}) holds.

So, in all Cases 2.2.1--2.2.9, (\ref{eq8kk}) holds.
Thus, in both Cases 2.1 and 2.2, (\ref{eq8kk}) holds.
The induction is completed.
We conclude that (\ref{eq8kk}) holds.

We get by (\ref{eq8kk}) for $\eta=n_2$ that 
there exist a deduction $C_1,\dots,C_{n_1},C_{n_1+1},\dots,C_{n_1+n_2}$, $C_\kappa\in \mi{GOrdCl}_{{\mc L}\cup \tilde{\mbb{W}}}$, $n_1+n_2\geq 1$, from $S$ by order hyperresolution,
an associated first-order language ${\mc L}_{n_1+n_2}={\mc L}_{n_1}\cup {\mc L}_{n_2}^2$, $S_{n_1+n_2}\subseteq \mi{GOrdCl}_{{\mc L}_{n_1+n_2}}$ satisfying that
$\mi{atoms}(S_{n_2}^2)\cup \mi{tcons}(S_{n_2}^2)\cup \mi{qatoms}(S_{n_2}^2)\subseteq \mi{atoms}(S_{n_1+n_2})\cup \{\gz,\gu\}\cup \mi{tcons}(S_{n_1+n_2})\cup \mi{qatoms}(S_{n_1+n_2})$;
${\mc L}_{n_1+n_2}$ is an expansion of ${\mc L}$ and a reduct of ${\mc L}\cup \tilde{\mbb{W}}$;
$n_1+n_2+1>n_1+n_2\geq 1$.
We put 
$C_{n_1+n_2+1}=\gz\gle \gu\in \mi{ordtcons}(S)\cup \mi{GInst}_{{\mc L}_{n_1+n_2}}(S)\subseteq \mi{GOrdCl}_{{\mc L}_{n_1+n_2}}\subseteq \mi{GOrdCl}_{{\mc L}\cup \tilde{\mbb{W}}}$,
${\mc L}_{n_1+n_2+1}={\mc L}_{n_1+n_2}$,
$S_{n_1+n_2+1}=S_{n_1+n_2}\cup \{C_{n_1+n_2+1}\}\subseteq \mi{GOrdCl}_{{\mc L}_{n_1+n_2+1}}=\mi{GOrdCl}_{{\mc L}_{n_1+n_2}}$.
Hence, $C_1,\dots,C_{n_1},C_{n_1+1},\dots,C_{n_1+n_2},C_{n_1+n_2+1}$, $C_\kappa\in \mi{GOrdCl}_{{\mc L}\cup \tilde{\mbb{W}}}$, $n_1+n_2+1>1$, is a deduction from $S$ by order hyperresolution
with an associated first-order language ${\mc L}_{n_1+n_2+1}$ and $S_{n_1+n_2+1}\subseteq \mi{GOrdCl}_{{\mc L}_{n_1+n_2+1}}$ satisfying 
$S_{n_1}\subseteq S_{n_1+n_2+1}$,
$A-\{a\}\subseteq \mi{atoms}(S_{n_1})\cup \mi{tcons}(S_{n_1})\cup \mi{qatoms}(S_{n_1})\subseteq \mi{atoms}(S_{n_1+n_2+1})\cup \mi{tcons}(S_{n_1+n_2+1})\cup \mi{qatoms}(S_{n_1+n_2+1})$,
$\mi{tcons}(C_{n_1+n_2+1})=\{\gz,\gu\}\subseteq \mi{tcons}(S_{n_1+n_2+1})$,
$a\in \mi{atoms}(S_{n_2}^2)\cup \mi{tcons}(S_{n_2}^2)\cup \mi{qatoms}(S_{n_2}^2)\subseteq \mi{atoms}(S_{n_1+n_2})\cup \{\gz,\gu\}\cup \mi{tcons}(S_{n_1+n_2})\cup \mi{qatoms}(S_{n_1+n_2})\subseteq 
      \mi{atoms}(S_{n_1+n_2+1})\cup \mi{tcons}(S_{n_1+n_2+1})\cup \mi{qatoms}(S_{n_1+n_2+1})$,
$a\in A$,
$A=(A-\{a\})\cup \{a\}\subseteq \mi{atoms}(S_{n_1+n_2+1})\cup \mi{tcons}(S_{n_1+n_2+1})\cup \mi{qatoms}(S_{n_1+n_2+1})$.
We put $n=n_1+n_2+1$.
Thus, $C_1,\dots,C_{n_1},C_{n_1+1},\dots,C_{n_1+n_2},C_n=C_{n_1+n_2+1}$, $C_\kappa\in \mi{GOrdCl}_{{\mc L}\cup \tilde{\mbb{W}}}$, $n=n_1+n_2+1>1$, is a deduction from $S$ by order hyperresolution
with an associated first-order language ${\mc L}_n={\mc L}_{n_1+n_2+1}$ and $S_n=S_{n_1+n_2+1}\subseteq \mi{GOrdCl}_{\mc L}=\mi{GOrdCl}_{{\mc L}_{n_1+n_2+1}}$ satisfying 
$A\subseteq \mi{atoms}(S_n)\cup \mi{tcons}(S_n)\cup \mi{qatoms}(S_n)=\mi{atoms}(S_{n_1+n_2+1})\cup \mi{tcons}(S_{n_1+n_2+1})\cup \mi{qatoms}(S_{n_1+n_2+1})$;
(\ref{eq8k}) holds.

So, in both Cases 1 and 2, (\ref{eq8k}) holds.
The induction is completed.
Thus, (\ref{eq8k}) holds.
\qed
\end{proof}

\subsection{Full proof of the statement (\ref{eq8l}) of Theorem \ref{T3}} 
\label{S7.15}

\begin{proof}   
We get that $\mi{tcons}(\mbb{S})\cap \overline{C}_{\mc L}=\mi{tcons}(S)\cap \overline{C}_{\mc L}\subseteq {\mc A}^\gu$,
$\mi{GConj}_{\mi{tcons}(S)\cap \overline{C}_{\mc L}}^{\mc L}\subseteq \mi{GConj}_{{\mc A}^\gu}^{{\mc L}\cup \tilde{\mbb{W}}^*}$, 
$\mi{atoms}(\mbb{S})\subseteq \mi{atoms}(\mi{clo}^{\mc H}(S))$,
$\{\gz,\gu\}\subseteq \mi{tcons}(\mbb{S})\subseteq \mi{tcons}(\mi{clo}^{\mc H}(S))$,
$\mi{qatoms}(\mbb{S})\subseteq \mi{qatoms}(\mi{clo}^{\mc H}(S))$,
$\varepsilon_1, \varepsilon_2\in \{\gu\}\cup \mi{GConj}_{{\mc A}^\gu}^{{\mc L}\cup \tilde{\mbb{W}}^*}=\{\gu\}\cup \mi{GConj}_{\mc A}^{{\mc L}\cup \tilde{\mbb{W}}^*}$,
$\mi{atoms}(\varepsilon_1)\cup \mi{tcons}(\varepsilon_1)\cup \mi{qatoms}(\varepsilon_1), \mi{atoms}(\varepsilon_2)\cup \mi{tcons}(\varepsilon_2)\cup \mi{qatoms}(\varepsilon_2)\subseteq {\mc A}^\gu$,
$\emptyset\neq \mi{atoms}(\varepsilon_1)\cup \mi{tcons}(\varepsilon_1)\cup \mi{qatoms}(\varepsilon_1)\cup \mi{atoms}(\varepsilon_2)\cup \mi{tcons}(\varepsilon_2)\cup \mi{qatoms}(\varepsilon_2)\subseteq_{\mc F} 
               {\mc A}^\gu=\mi{atoms}(\mbb{S})\cup \{\gu\}\cup (\mi{tcons}(\mbb{S})\cap \overline{C}_{\mc L})\cup \mi{qatoms}(\mbb{S})\subseteq
               \mi{atoms}(\mi{clo}^{\mc H}(S))\cup \mi{tcons}(\mi{clo}^{\mc H}(S))\cup \mi{qatoms}(\mi{clo}^{\mc H}(S))$;
by (\ref{eq8k}) for $\mi{atoms}(\varepsilon_1)\cup \mi{tcons}(\varepsilon_1)\cup \mi{qatoms}(\varepsilon_1)\cup \mi{atoms}(\varepsilon_2)\cup \mi{tcons}(\varepsilon_2)\cup \mi{qatoms}(\varepsilon_2)$, 
there exist a deduction $C_1,\dots,C_n$, $C_\kappa\in \mi{GOrdCl}_{{\mc L}\cup \tilde{\mbb{W}}}$, $n\geq 1$, from $S$ by order hyperresolution,
an associated first-order language ${\mc L}_n$, $S_n\subseteq \mi{GOrdCl}_{{\mc L}_n}$ satisfying 
$\mi{atoms}(\varepsilon_1)\cup \mi{tcons}(\varepsilon_1)\cup \mi{qatoms}(\varepsilon_1)\cup \mi{atoms}(\varepsilon_2)\cup \mi{tcons}(\varepsilon_2)\cup \mi{qatoms}(\varepsilon_2)\subseteq 
 \mi{atoms}(S_n)\cup \mi{tcons}(S_n)\cup \mi{qatoms}(S_n)$;
for both $i$, 
if $\varepsilon_i\in \mi{GConj}_{{\mc A}^\gu}^{{\mc L}\cup \tilde{\mbb{W}}^*}$,
$\mi{atoms}(\varepsilon_i)\subseteq \mi{atoms}(S_n)\subseteq \mi{GAtom}_{{\mc L}_n}$,
$\mi{tcons}(\varepsilon_i)\subseteq \overline{C}_{\mc L}$,
$\mi{tcons}(\varepsilon_i)\subseteq \mi{tcons}(S_n)$,
$\mi{qatoms}(\varepsilon_i)\subseteq \mi{qatoms}(S_n)\subseteq \mi{GQAtom}_{{\mc L}_n}$,
$\mi{atoms}(\varepsilon_i)\cup \mi{tcons}(\varepsilon_i)\cup \mi{qatoms}(\varepsilon_i)\subseteq \mi{atoms}(S_n)\cup (\mi{tcons}(S_n)\cap \overline{C}_{\mc L})\cup \mi{qatoms}(S_n)$,
$\varepsilon_i\in \mi{GConj}_{\mi{atoms}(S_n)\cup (\mi{tcons}(S_n)\cap \overline{C}_{\mc L})\cup \mi{qatoms}(S_n)}^{{\mc L}_n}$;
$\varepsilon_1, \varepsilon_2\in \{\gu\}\cup \mi{GConj}_{\mi{atoms}(S_n)\cup (\mi{tcons}(S_n)\cap \overline{C}_{\mc L})\cup \mi{qatoms}(S_n)}^{{\mc L}_n}$,
$(\mi{atoms}(\varepsilon_1)\cup \mi{tcons}(\varepsilon_1)\cup \mi{qatoms}(\varepsilon_1))\cap (\mi{atoms}(\varepsilon_2)\cup \mi{tcons}(\varepsilon_2)\cup \mi{qatoms}(\varepsilon_2))=\emptyset$,
either $\{\varepsilon_1,\varepsilon_2\}\subseteq \mi{GConj}_{\mi{tcons}(S)\cap \overline{C}_{\mc L}}^{\mc L}$ or $\{\varepsilon_1,\varepsilon_2\}\not\subseteq \mi{GConj}_{\mi{tcons}(S)\cap \overline{C}_{\mc L}}^{\mc L}$;
either $\{\varepsilon_1,\varepsilon_2\}\subseteq \mi{GConj}_{\mi{tcons}(S)\cap \overline{C}_{\mc L}}^{\mc L}$,
either $\underline{\varepsilon_1}<\underline{\varepsilon_2}$, $\varepsilon_1\gle \varepsilon_2\in \mi{ordtcons}(S)\subseteq \mbb{S}$, 
or $\underline{\varepsilon_1}=\underline{\varepsilon_2}$, $\varepsilon_1\geql \varepsilon_2\in \mi{ordtcons}(S)\subseteq \mbb{S}$, 
or $\underline{\varepsilon_2}<\underline{\varepsilon_1}$, $\varepsilon_2\gle \varepsilon_1\in \mi{ordtcons}(S)\subseteq \mbb{S}$;
(a) holds;
or $\{\varepsilon_1,\varepsilon_2\}\not\subseteq \mi{GConj}_{\mi{tcons}(S)\cap \overline{C}_{\mc L}}^{\mc L}$,
$\mi{tcons}(S_n)\subseteq \{\gz,\gu\}\cup \mi{tcons}(S)$,
$\mi{tcons}(S_n)\cap \overline{C}_{\mc L}\subseteq (\{\gz,\gu\}\cup \mi{tcons}(S))\cap \overline{C}_{\mc L}=(\{\gz,\gu\}\cap \overline{C}_{\mc L})\cup (\mi{tcons}(S)\cap \overline{C}_{\mc L})=
                                                   \mi{tcons}(S)\cap \overline{C}_{\mc L}$,
$\{\varepsilon_1,\varepsilon_2\}\not\subseteq \mi{GConj}_{\mi{tcons}(S_n)\cap \overline{C}_{\mc L}}^{\mc L}\subseteq \mi{GConj}_{\mi{tcons}(S)\cap \overline{C}_{\mc L}}^{\mc L}$;
${\mc L}_n$ is a reduct of ${\mc L}\cup \tilde{\mbb{W}}$;
$n+1>n\geq 1$.
We put
$C_{n+1}=\varepsilon_1\gleq \varepsilon_2\vee \varepsilon_2\gle \varepsilon_1\in \mi{GOrdCl}_{{\mc L}_n}\subseteq \mi{GOrdCl}_{{\mc L}\cup \tilde{\mbb{W}}}$;
$C_{n+1}$ is an order dichotomy resolvent of $\varepsilon_1$ and $\varepsilon_2$ applying Rule (\cref{ceq4hr0000}) with respect to $n$, ${\mc L}_n$, and $S_n$;
${\mc L}_{n+1}={\mc L}_n$,
$S_{n+1}=S_n\cup \{C_{n+1}\}\subseteq \mi{GOrdCl}_{{\mc L}_{n+1}}=\mi{GOrdCl}_{{\mc L}_n}$.
Hence, $\mi{atoms}(\varepsilon_1)\cup \mi{tcons}(\varepsilon_1)\cup \mi{qatoms}(\varepsilon_1)\cup \mi{atoms}(\varepsilon_2)\cup \mi{tcons}(\varepsilon_2)\cup \mi{qatoms}(\varepsilon_2)\subseteq 
        \mi{atoms}(S_n)\cup \mi{tcons}(S_n)\cup \mi{qatoms}(S_n)$,
$\mi{atoms}(\varepsilon_1)\cup \mi{qatoms}(\varepsilon_1)\cup \mi{atoms}(\varepsilon_2)\cup \mi{qatoms}(\varepsilon_2)=
 \{a_1,\dots,a_\lambda\}\subseteq \mi{atoms}(S_n)\cup \mi{qatoms}(S_n)\subseteq \mi{atoms}(S_{n+1})\cup \mi{qatoms}(S_{n+1})\subseteq \mi{GAtom}_{{\mc L}_{n+1}}\cup \mi{GQAtom}_{{\mc L}_{n+1}}$,
$\{a_1,\dots,a_\lambda\}\subseteq \mi{GConj}_{{\mc L}_{n+1}}$;
${\mc L}_{n+1}={\mc L}_n$ is a reduct of ${\mc L}\cup \tilde{\mbb{W}}$;
for all $1\leq k\leq \lambda$, $n+1+k>n+1>1$.
We put
$C_{n+1+k}=a_k\geql \gz\vee \gz\gle a_k\in \mi{GOrdCl}_{{\mc L}_{n+k}}\subseteq \mi{GOrdCl}_{{\mc L}\cup \tilde{\mbb{W}}}$;
$C_{n+1+k}$ is an order $\gz$-dichotomy resolvent of $a_k$ applying Rule (\cref{ceq4hr00}) with respect to $n+k$, ${\mc L}_{n+k}$, and $S_{n+k}$;
${\mc L}_{n+1+k}={\mc L}_{n+k}$,
$S_{n+1+k}=S_{n+k}\cup \{C_{n+1+k}\}\subseteq \mi{GOrdCl}_{{\mc L}_{n+1+k}}=\mi{GOrdCl}_{{\mc L}_{n+k}}$, $k=1,\dots,\lambda$.
Hence, for all $1\leq k\leq \lambda$, 
$\{a_{k+1},\dots,a_\lambda\}\subseteq \mi{atoms}(S_{n+k})\cup \mi{qatoms}(S_{n+k})\subseteq \mi{atoms}(S_{n+1+k})\cup \mi{qatoms}(S_{n+1+k})\subseteq \mi{GAtom}_{{\mc L}_{n+1+k}}\cup \mi{GQAtom}_{{\mc L}_{n+1+k}}$,
$\{a_{k+1},\dots,a_\lambda\}\subseteq \mi{GConj}_{{\mc L}_{n+1+k}}$;
${\mc L}_{n+1+k}={\mc L}_{n+k}$ is a reduct of ${\mc L}\cup \tilde{\mbb{W}}$;
$C_1,\dots,C_n,C_{n+1},C_{n+2},\dots,C_{n+1+\lambda}$, $C_\kappa\in \mi{GOrdCl}_{{\mc L}\cup \tilde{\mbb{W}}}$, $n+1+\lambda>1$, is a deduction from $S$ by order hyperresolution;
$C_{n+1}=\varepsilon_1\gleq \varepsilon_2\vee \varepsilon_2\gle \varepsilon_1,
 C_{n+2}=a_1\geql \gz\vee \gz\gle a_1,\dots,
 C_{n+1+\lambda}=a_\lambda\geql \gz\vee \gz\gle a_\lambda\in S_{n+1+\lambda}=\{C_1,\dots,C_{n+1+\lambda}\}\subseteq \mi{clo}^{\mc H}(S)$;
there does not exist a contradiction of $\mbb{S}$;
$\varepsilon_1\gleq \varepsilon_2\in \mbb{S}$ or $\varepsilon_2\gle \varepsilon_1\in \mbb{S}$;
for all $1\leq k\leq \lambda$, 
$a_k\geql \gz\in \mbb{S}$ or $\gz\gle a_k\in \mbb{S}$,
$\mi{atoms}(\varepsilon_1)\cup \mi{qatoms}(\varepsilon_1), \mi{atoms}(\varepsilon_2)\cup \mi{qatoms}(\varepsilon_2)\subseteq {\mc A}^\gu$,
$a_k\in \mi{atoms}(\varepsilon_1)\cup \mi{qatoms}(\varepsilon_1)\cup \mi{atoms}(\varepsilon_2)\cup \mi{qatoms}(\varepsilon_2)\subseteq {\mc A}^\gu\subseteq {\mc A}$,
$a_k\in \mi{GConj}_{\mc A}^{{\mc L}\cup \tilde{\mbb{W}}^*}$,
either $a_k\geql \gz\in \mbb{S}$ or $\gz\gle a_k\in \mbb{S}$;
either there exists $1\leq k^*\leq \lambda$ satisfying $a_{k^*}\in \mi{atoms}(\varepsilon_1)\cup \mi{qatoms}(\varepsilon_1)$ and $a_{k^*}\geql \gz\in \mbb{S}$,
or for all $1\leq k\leq \lambda$ satisfying $a_k\in \mi{atoms}(\varepsilon_1)\cup \mi{qatoms}(\varepsilon_1)$, $\gz\gle a_k\in \mbb{S}$;
either there exists $1\leq k^*\leq \lambda$ satisfying $a_{k^*}\in \mi{atoms}(\varepsilon_1)\cup \mi{qatoms}(\varepsilon_1)$ and $a_{k^*}\geql \gz\in \mbb{S}$;
$\varepsilon_1\neq \gu$,
$\varepsilon_1\in \mi{GConj}_{\mc A}^{{\mc L}\cup \tilde{\mbb{W}}^*}$;
either $\varepsilon_2=\gu$;
$\varepsilon_2\gle \varepsilon_1=\gu\gle \varepsilon_1\in \mi{GOrdLit}_{{\mc L}\cup \tilde{\mbb{W}}^*}$ is a contradiction; 
$\varepsilon_2\gle \varepsilon_1\not\in \mbb{S}$;
or $\varepsilon_2\in \mi{GConj}_{\mc A}^{{\mc L}\cup \tilde{\mbb{W}}^*}$,
$\varepsilon_2\gle \varepsilon_1\not\in \mbb{S}$;
$\varepsilon_2\gle \varepsilon_1\not\in \mbb{S}$,
$\varepsilon_1\gleq \varepsilon_2\in \mbb{S}$;
or for all $1\leq k\leq \lambda$ satisfying $a_k\in \mi{atoms}(\varepsilon_1)\cup \mi{qatoms}(\varepsilon_1)$, $\gz\gle a_k\in \mbb{S}$;
either there exists $1\leq k^*\leq \lambda$ satisfying $a_{k^*}\in \mi{atoms}(\varepsilon_2)\cup \mi{qatoms}(\varepsilon_2)$ and $a_{k^*}\geql \gz\in \mbb{S}$,
or for all $1\leq k\leq \lambda$ satisfying $a_k\in \mi{atoms}(\varepsilon_2)\cup \mi{qatoms}(\varepsilon_2)$, $\gz\gle a_k\in \mbb{S}$;
either there exists $1\leq k^*\leq \lambda$ satisfying $a_{k^*}\in \mi{atoms}(\varepsilon_2)\cup \mi{qatoms}(\varepsilon_2)$ and $a_{k^*}\geql \gz\in \mbb{S}$;
$\varepsilon_2\neq \gu$,
$\varepsilon_2\in \mi{GConj}_{\mc A}^{{\mc L}\cup \tilde{\mbb{W}}^*}$,
$\varepsilon_1\gleq \varepsilon_2\not\in \mbb{S}$,
$\varepsilon_2\gle \varepsilon_1\in \mbb{S}$;
or for all $1\leq k\leq \lambda$ satisfying $a_k\in \mi{atoms}(\varepsilon_2)\cup \mi{qatoms}(\varepsilon_2)$, $\gz\gle a_k\in \mbb{S}$;
either $\varepsilon_2=\gu$;
$\varepsilon_2\gle \varepsilon_1=\gu\gle \varepsilon_1\in \mi{GOrdLit}_{{\mc L}\cup \tilde{\mbb{W}}^*}$ is a contradiction;
$\varepsilon_2\gle \varepsilon_1\not\in \mbb{S}$,
$\varepsilon_1\gleq \varepsilon_2\in \mbb{S}$;
or $\varepsilon_2\in \mi{GConj}_{{\mc A}^\gu}^{{\mc L}\cup \tilde{\mbb{W}}^*}$;
either $\{\varepsilon_1\gleq \varepsilon_2,\varepsilon_2\gle \varepsilon_1\}\subseteq \mbb{S}$;
${\mc A}^\gu=\mi{atoms}(\mbb{S})\cup \{\gu\}\cup (\mi{tcons}(\mbb{S})\cap \overline{C}_{\mc L})\cup \mi{qatoms}(\mbb{S})\subseteq
             \mi{GAtom}_{{\mc L}\cup \tilde{\mbb{W}}^*}\cup \{\gu\}\cup \overline{C}_{\mc L}\cup \mi{GQAtom}_{{\mc L}\cup \tilde{\mbb{W}}^*}$,
$\varepsilon_1\gleq \varepsilon_2, \varepsilon_2\gle \varepsilon_1\in \mi{GOrdLit}_{{\mc A}^\gu}^{{\mc L}\cup \tilde{\mbb{W}}^*}\subseteq
                                                                      \mi{GOrdLit}_{\mi{GAtom}_{{\mc L}\cup \tilde{\mbb{W}}^*}\cup \{\gu\}\cup \overline{C}_{\mc L}\cup \mi{GQAtom}_{{\mc L}\cup \tilde{\mbb{W}}^*}}^{{\mc L}\cup \tilde{\mbb{W}}^*}$,
$(\mi{atoms}(\varepsilon_1)\cup \mi{tcons}(\varepsilon_1)\cup \mi{qatoms}(\varepsilon_1))\cap (\mi{atoms}(\varepsilon_2)\cup \mi{tcons}(\varepsilon_2)\cup \mi{qatoms}(\varepsilon_2))=\emptyset$,
$\varepsilon_1\neq \gz$,
$\varepsilon_2\not\in \{\gz,\gu\}$,
$\varepsilon_2\not\sqsubseteq \varepsilon_1$;
$\varepsilon_1\gleq \varepsilon_2$ and $\varepsilon_2\gle \varepsilon_1$ are not contradictions and tautologies;
$\{\varepsilon_1\gleq \varepsilon_2,\varepsilon_2\gle \varepsilon_1\}\subseteq \mbb{S}$ is guarded with respect to $\mbb{S}$;
$\varepsilon_1\gleq \varepsilon_2, \varepsilon_2\gle \varepsilon_1\in \langle \mbb{S}\rangle$;
$(\varepsilon_1\gleq \varepsilon_2)\mult (\varepsilon_2\gle \varepsilon_1)=(\varepsilon_1\mult \varepsilon_2)\gle (\varepsilon_1\mult \varepsilon_2)$ is a contradiction, 
which is a contradiction that there does not exist a contradiction of $\mbb{S}$;
or $\{\varepsilon_1\gleq \varepsilon_2,\varepsilon_2\gle \varepsilon_1\}\not\subseteq \mbb{S}$,
either $\varepsilon_1\gleq \varepsilon_2\in \mbb{S}$ or $\varepsilon_2\gle \varepsilon_1\in \mbb{S}$;
(b) holds.
So, (\ref{eq8l}) holds.
\qed
\end{proof}

\subsection{Full proof of the statement (\ref{eq8m}) of Theorem \ref{T3}} 
\label{S7.16}

\begin{proof}
We get that $C\in S\subseteq \mi{OrdCl}_{\mc L}$,
$\mi{freevars}(C)\subseteq_{\mc F} \mi{Var}_{\mc L}$,
$e\in {\mc S}_{\mf M}$,
$e : \mi{Var}_{\mc L}\longrightarrow {\mc U}_{\mf M}=\mi{GTerm}_{{\mc L}\cup \tilde{\mbb{W}}^*}$,
$e|_{\mi{freevars}(C)} : \mi{freevars}(C)\longrightarrow \mi{GTerm}_{{\mc L}\cup \tilde{\mbb{W}}^*}$,
$e|_{\mi{freevars}(C)}\in \mi{Subst}_{{\mc L}\cup \tilde{\mbb{W}}^*}$,
$\mi{dom}(e|_{\mi{freevars}(C)})=\mi{freevars}(C)$;
for all $x\in \mi{freevars}(C)$, 
$e|_{\mi{freevars}(C)}(x)\in \mi{GTerm}_{{\mc L}\cup \tilde{\mbb{W}}^*}$,
$\mi{vars}(e|_{\mi{freevars}(C)}(x))=\emptyset$,
$\mi{funcs}(e|_{\mi{freevars}(C)}(x))\subseteq_{\mc F} \mi{Func}_{{\mc L}\cup \tilde{\mbb{W}}^*}$;
$\mi{range}(e|_{\mi{freevars}(C)})=\bigcup_{x\in \mi{freevars}(C)} \mi{vars}(e|_{\mi{freevars}(C)}(x))=\emptyset$,
$\bigcup_{x\in \mi{freevars}(C)} \mi{funcs}(e|_{\mi{freevars}(C)}(x))\subseteq_{\mc F}\linebreak[4] \mi{Func}_{{\mc L}\cup \tilde{\mbb{W}}^*}=\mi{Func}_{\mc L}\cup \tilde{\mbb{W}}^*$,
$\mi{funcs}(\mbb{S})\subseteq \mi{funcs}(\mi{clo}^{\mc H}(S))$,
$(\bigcup_{x\in \mi{freevars}(C)} \mi{funcs}(e|_{\mi{freevars}(C)}(x)))\cap \tilde{\mbb{W}}^*\subseteq_{\mc F} \tilde{\mbb{W}}^*=\mi{funcs}(\mbb{S})\cap \tilde{\mbb{W}}\subseteq 
                                                                                                               \mi{funcs}(\mi{clo}^{\mc H}(S))$,
$\gz\gle \gu\in \mi{clo}^{\mc H}(S)$,
$\gz\in \mi{tcons}(\mi{clo}^{\mc H}(S))$;
there exists $\gz\in A\subseteq_{\mc F} \mi{atoms}(\mi{clo}^{\mc H}(S))\cup \mi{tcons}(\mi{clo}^{\mc H}(S))\cup \mi{qatoms}(\mi{clo}^{\mc H}(S))$ satisfying
$(\bigcup_{x\in \mi{freevars}(C)} \mi{funcs}(e|_{\mi{freevars}(C)}(x)))\cap \tilde{\mbb{W}}^*\subseteq \mi{funcs}(A)$;
by (\ref{eq8k}), there exist a deduction $C_1,\dots,C_n$, $C_\kappa\in \mi{GOrdCl}_{{\mc L}\cup \tilde{\mbb{W}}}$, $n\geq 1$, from $S$ by order hyperresolution,
an associated first-order language ${\mc L}_n$, $S_n\subseteq \mi{GOrdCl}_{{\mc L}_n}$ satisfying $A\subseteq \mi{atoms}(S_n)\cup \mi{tcons}(S_n)\cup \mi{qatoms}(S_n)$;
${\mc L}_n$ is an expansion of ${\mc L}$ and a reduct of ${\mc L}\cup \tilde{\mbb{W}}$;
$\mi{Func}_{\mc L}\subseteq \mi{Func}_{{\mc L}_n}$,
$(\bigcup_{x\in \mi{freevars}(C)} \mi{funcs}(e|_{\mi{freevars}(C)}(x)))\cap \tilde{\mbb{W}}^*\subseteq \mi{funcs}(A)\subseteq \mi{funcs}(S_n)\subseteq \mi{Func}_{{\mc L}_n}$,
$\bigcup_{x\in \mi{freevars}(C)} \mi{funcs}(e|_{\mi{freevars}(C)}(x))=
 (\bigcup_{x\in \mi{freevars}(C)} \mi{funcs}(e|_{\mi{freevars}(C)}(x)))\cap (\mi{Func}_{\mc L}\cup \tilde{\mbb{W}}^*)=
 ((\bigcup_{x\in \mi{freevars}(C)} \mi{funcs}(e|_{\mi{freevars}(C)}(x)))\cap \mi{Func}_{\mc L})\cup 
 ((\bigcup_{x\in \mi{freevars}(C)} \mi{funcs}(e|_{\mi{freevars}(C)}(x)))\cap \tilde{\mbb{W}}^*)\subseteq \mi{Func}_{{\mc L}_n}$,
$e|_{\mi{freevars}(C)} : \mi{freevars}(C)\longrightarrow \mi{GTerm}_{{\mc L}_n}$,
$e|_{\mi{freevars}(C)}\in \mi{Subst}_{{\mc L}_n}$,
$C\in S\subseteq \mi{OrdCl}_{\mc L}\subseteq \mi{OrdCl}_{{\mc L}_n}$,
$\mi{boundvars}(C)\cap \mi{range}(e|_{\mi{freevars}(C)})=\emptyset$;
$e|_{\mi{freevars}(C)}$ is applicable to $C$;
$\mi{freevars}(C(e|_{\mi{freevars}(C)}))=\mi{range}(e|_{\mi{freevars}(C)})=\emptyset$;
$C(e|_{\mi{freevars}(C)})$ is closed;
$C(e|_{\mi{freevars}(C)})\in \mi{GInst}_{{\mc L}_n}(S)\subseteq \mi{GOrdCl}_{{\mc L}_n}\subseteq \mi{GOrdCl}_{{\mc L}\cup \tilde{\mbb{W}}}$,
$n+1>n\geq 1$.
We put 
$C_{n+1}=C(e|_{\mi{freevars}(C)})\in \mi{GInst}_{{\mc L}_n}(S)\subseteq \mi{GOrdCl}_{{\mc L}_n}\subseteq \mi{GOrdCl}_{{\mc L}\cup \tilde{\mbb{W}}}$,
${\mc L}_{n+1}={\mc L}_n$,
$S_{n+1}=S_n\cup \{C_{n+1}\}\subseteq \mi{GOrdCl}_{{\mc L}_{n+1}}=\mi{GOrdCl}_{{\mc L}_n}$.
Hence, $C_1,\dots,C_n,C_{n+1}$, $C_\kappa\in \mi{GOrdCl}_{{\mc L}\cup \tilde{\mbb{W}}}$, $n+1>1$, is a deduction of $C_{n+1}$ from $S$ by order hyperresolution;
$C_{n+1}=C(e|_{\mi{freevars}(C)})\in \mi{clo}^{\mc H}(S)$;
(\ref{eq8m}) holds.
\qed
\end{proof}

\subsection{Full proof of the statement (\ref{eq8az}) of Theorem \ref{T3}} 
\label{S7.17}

\begin{alignat*}{1}
\tag{(\ref{eq8az})}
& \begin{minipage}[t]{\linewidth-15mm}
  For all $a\in \mi{atoms}(\mbb{S})\cup \mi{qatoms}(\mbb{S})$, either $a\geql \gz\in \mbb{S}$ or $\gz\gle a\in \mbb{S}$.
  \end{minipage}
\end{alignat*}
The proof is a straightforward consequence of (\ref{eq8k}).

\begin{proof}
Let $a\in \mi{atoms}(\mbb{S})\cup \mi{qatoms}(\mbb{S})$.
Then $\{a\}\subseteq \mi{atoms}(\mbb{S})\cup \mi{qatoms}(\mbb{S})\subseteq \mi{atoms}(\mi{clo}^{\mc H}(S))\cup \mi{tcons}(\mi{clo}^{\mc H}(S))\cup \mi{qatoms}(\mi{clo}^{\mc H}(S))$;
by (\ref{eq8k}) for $\{a\}$, 
there exist a deduction $C_1,\dots,C_n$, $C_\kappa\in \mi{GOrdCl}_{{\mc L}\cup \tilde{\mbb{W}}}$, $n\geq 1$, from $S$ by order hyperresolution,
an associated first-order language ${\mc L}_n$, $S_n\subseteq \mi{GOrdCl}_{{\mc L}_n}$ satisfying $\{a\}\subseteq \mi{atoms}(S_n)\cup \mi{tcons}(S_n)\cup \mi{qatoms}(S_n)$;
$a\in \mi{atoms}(S_n)\cup \mi{qatoms}(S_n)\subseteq \mi{GAtom}_{{\mc L}_n}\cup \mi{GQAtom}_{{\mc L}_n}$,
$a\in \mi{GConj}_{{\mc L}_n}$;
${\mc L}_n$ is a reduct of ${\mc L}\cup \tilde{\mbb{W}}$;
$n+1>n\geq 1$.
We put
$C_{n+1}=a\geql \gz\vee \gz\gle a\in \mi{GOrdCl}_{{\mc L}_n}\subseteq \mi{GOrdCl}_{{\mc L}\cup \tilde{\mbb{W}}}$;
$C_{n+1}$ is an order $\gz$-dichotomy resolvent of $a$ applying Rule (\cref{ceq4hr00}) with respect to $n$, ${\mc L}_n$, and $S_n$;
${\mc L}_{n+1}={\mc L}_n$,
$S_{n+1}=S_n\cup \{C_{n+1}\}\subseteq \mi{GOrdCl}_{{\mc L}_{n+1}}=\mi{GOrdCl}_{{\mc L}_n}$.
Hence, $C_1,\dots,C_n,C_{n+1}$, $C_\kappa\in \mi{GOrdCl}_{{\mc L}\cup \tilde{\mbb{W}}}$, $n+1>1$, is a deduction of $C_{n+1}$ from $S$ by order hyperresolution;
$C_{n+1}=a\geql \gz\vee \gz\gle a\in \mi{clo}^{\mc H}(S)$,
$a\in \mi{atoms}(\mbb{S})\cup \mi{qatoms}(\mbb{S})$,
$a\in \mi{GConj}_{\mc A}^{{\mc L}\cup \tilde{\mbb{W}}^*}$;
there does not exist a contradiction of $\mbb{S}$;
either $a\geql \gz\in \mbb{S}$ or $\gz\gle a\in \mbb{S}$;
for all $a\in \mi{atoms}(\mbb{S})\cup \mi{qatoms}(\mbb{S})$, either $a\geql \gz\in \mbb{S}$ or $\gz\gle a\in \mbb{S}$;
(\ref{eq8az}) holds.
\qed
\end{proof}

\subsection{Full proof of the statement (\ref{eq8aaaaz}) of Theorem \ref{T3}} 
\label{S7.18}

\begin{alignat*}{1}
\tag{(\ref{eq8aaaaz})}
& \begin{minipage}[t]{\linewidth-15mm}
  For all $a\in \mi{atoms}(\mbb{S})\cup \mi{qatoms}(\mbb{S})$, $a\gleq \gu\in \mbb{S}$.
  \end{minipage}
\end{alignat*}
The proof is a straightforward consequence of (\ref{eq8k}).

\begin{proof}
Let $a\in \mi{atoms}(\mbb{S})\cup \mi{qatoms}(\mbb{S})$.
Then $\{a\}\subseteq \mi{atoms}(\mbb{S})\cup \mi{qatoms}(\mbb{S})\subseteq \mi{atoms}(\mi{clo}^{\mc H}(S))\cup \mi{tcons}(\mi{clo}^{\mc H}(S))\cup \mi{qatoms}(\mi{clo}^{\mc H}(S))$;
by (\ref{eq8k}) for $\{a\}$, 
there exist a deduction $C_1,\dots,C_n$, $C_\kappa\in \mi{GOrdCl}_{{\mc L}\cup \tilde{\mbb{W}}}$, $n\geq 1$, from $S$ by order hyperresolution,
an associated first-order language ${\mc L}_n$, $S_n\subseteq \mi{GOrdCl}_{{\mc L}_n}$ satisfying $\{a\}\subseteq \mi{atoms}(S_n)\cup \mi{tcons}(S_n)\cup \mi{qatoms}(S_n)$;
$a\in \mi{atoms}(S_n)\cup \mi{qatoms}(S_n)\subseteq \mi{GAtom}_{{\mc L}_n}\cup \mi{GQAtom}_{{\mc L}_n}$,
$a\in \mi{GConj}_{{\mc L}_n}$;
${\mc L}_n$ is a reduct of ${\mc L}\cup \tilde{\mbb{W}}$;
$n+1>n\geq 1$.
We put
$C_{n+1}=a\gleq \gu\in \mi{GOrdCl}_{{\mc L}_n}\subseteq \mi{GOrdCl}_{{\mc L}\cup \tilde{\mbb{W}}}$;
$C_{n+1}$ is an order $\gu$-dichotomy resolvent of $a$ applying Rule (\cref{ceq4hr000}) with respect to $n$, ${\mc L}_n$, and $S_n$;
${\mc L}_{n+1}={\mc L}_n$,
$S_{n+1}=S_n\cup \{C_{n+1}\}\subseteq \mi{GOrdCl}_{{\mc L}_{n+1}}=\mi{GOrdCl}_{{\mc L}_n}$.
Hence, $C_1,\dots,C_n,C_{n+1}$, $C_\kappa\in \mi{GOrdCl}_{{\mc L}\cup \tilde{\mbb{W}}}$, $n+1>1$, is a deduction of $C_{n+1}$ from $S$ by order hyperresolution;
$C_{n+1}=a\gleq \gu\in \mi{clo}^{\mc H}(S)$,
$a\gleq \gu\in \mbb{S}$;
for all $a\in \mi{atoms}(\mbb{S})\cup \mi{qatoms}(\mbb{S})$, $a\gleq \gu\in \mbb{S}$;
(\ref{eq8aaaaz}) holds.
\qed
\end{proof}

\subsection{Full proof of the statement (\ref{eq8n}) of Theorem \ref{T3}} 
\label{S7.19}

\begin{proof}
We get that $Q x\, a\in \mi{qatoms}(\mbb{S})\subseteq \mi{qatoms}(\mi{clo}^{\mc H}(S))$,
$u\in {\mc U}_{\mf M}=\mi{GTerm}_{{\mc L}\cup \tilde{\mbb{W}}^*}$,
$\mi{funcs}(u)\subseteq_{\mc F} \mi{Func}_{{\mc L}\cup \tilde{\mbb{W}}^*}=\mi{Func}_{\mc L}\cup \tilde{\mbb{W}}^*$,
$\mi{funcs}(\mbb{S})\subseteq \mi{funcs}(\mi{clo}^{\mc H}(S))$,
$\mi{funcs}(u)\cap \tilde{\mbb{W}}^*\subseteq_{\mc F} \tilde{\mbb{W}}^*=\mi{funcs}(\mbb{S})\cap \tilde{\mbb{W}}\subseteq \mi{funcs}(\mi{clo}^{\mc H}(S))$;
there exists $Q x\, a\in A\subseteq_{\mc F} \mi{atoms}(\mi{clo}^{\mc H}(S))\cup \mi{tcons}(\mi{clo}^{\mc H}(S))\cup \mi{qatoms}(\mi{clo}^{\mc H}(S))$ satisfying
$\mi{funcs}(u)\cap \tilde{\mbb{W}}^*\subseteq \mi{funcs}(A)$;
by (\ref{eq8k}), there exist a deduction $C_1,\dots,C_n$, $C_\kappa\in \mi{GOrdCl}_{{\mc L}\cup \tilde{\mbb{W}}}$, $n\geq 1$, from $S$ by order hyperresolution,
an associated first-order language ${\mc L}_n$, $S_n\subseteq \mi{GOrdCl}_{{\mc L}_n}$ satisfying $Q x\, a\in A\subseteq \mi{atoms}(S_n)\cup \mi{tcons}(S_n)\cup \mi{qatoms}(S_n)$;
$Q x\, a\in \mi{qatoms}(S_n)$;
${\mc L}_n$ is an expansion of ${\mc L}$ and a reduct of ${\mc L}\cup \tilde{\mbb{W}}$;
$\mi{Func}_{\mc L}\subseteq \mi{Func}_{{\mc L}_n}$,
$\mi{funcs}(u)\cap \tilde{\mbb{W}}^*\subseteq \mi{funcs}(A)\subseteq \mi{funcs}(S_n)\subseteq \mi{Func}_{{\mc L}_n}$,
$\mi{funcs}(u)=\mi{funcs}(u)\cap (\mi{Func}_{\mc L}\cup \tilde{\mbb{W}}^*)=(\mi{funcs}(u)\cap \mi{Func}_{\mc L})\cup (\mi{funcs}(u)\cap \tilde{\mbb{W}}^*)\subseteq \mi{Func}_{{\mc L}_n}$,
$u\in \mi{GTerm}_{{\mc L}_n}$.
We distinguish two cases for $Q\in \{\forall,\exists\}$.

Case 1:
$Q=\forall$.
Then $Q x\, a=\forall x\, a\in \mi{qatoms}(S_n)\subseteq \mi{GQAtom}_{{\mc L}_n}$,
$\forall x\, a\in \mi{GConj}_{{\mc L}_n}$,
$a\in \mi{Atom}_{{\mc L}_n}$, $\mi{vars}(a)=\{x\}$,
$u\in \mi{GTerm}_{{\mc L}_n}$,
$x/u\in \mi{Subst}_{{\mc L}_n}$;
$x/u$ is applicable to $a$;
$a(x/u)\in \mi{GAtom}_{{\mc L}_n}$,
$a(x/u)\in \mi{GConj}_{{\mc L}_n}$;
${\mc L}_n$ is a reduct of ${\mc L}\cup \tilde{\mbb{W}}$;
$n+1>n\geq 1$.
We put 
$\gamma=x/u\in \mi{Subst}_{{\mc L}_n}$, $\mi{dom}(\gamma)=\mi{vars}(a)=\{x\}$; $\gamma$ is applicable to $a$; $a\gamma=a(x/u)\in \mi{GConj}_{{\mc L}_n}$,
$C_{n+1}=\forall x\, a\gleq a\gamma\in \mi{GOrdCl}_{{\mc L}_n}\subseteq \mi{GOrdCl}_{{\mc L}\cup \tilde{\mbb{W}}}$;
$C_{n+1}$ is an order $\forall$-quantification resolvent of $\forall x\, a$ applying Rule (\cref{ceq4hr1}) with respect to $n$, ${\mc L}_n$, and $S_n$;
${\mc L}_{n+1}={\mc L}_n$,
$S_{n+1}=S_n\cup \{C_{n+1}\}\subseteq \mi{GOrdCl}_{{\mc L}_{n+1}}=\mi{GOrdCl}_{{\mc L}_n}$.
Hence, $a\gamma=a(x/u)\in \mi{atoms}(C_{n+1})\subseteq \mi{atoms}(S_{n+1})\subseteq \mi{GAtom}_{{\mc L}_{n+1}}$,
$a\gamma\in \mi{GConj}_{{\mc L}_{n+1}}$;
${\mc L}_{n+1}={\mc L}_n$ is a reduct of ${\mc L}\cup \tilde{\mbb{W}}$;
$n+2>n+1>1$. 
We put
$C_{n+2}=a\gamma\geql \gz\vee \gz\gle a\gamma\in \mi{GOrdCl}_{{\mc L}_{n+1}}\subseteq \mi{GOrdCl}_{{\mc L}\cup \tilde{\mbb{W}}}$;
$C_{n+2}$ is an order $\gz$-dichotomy resolvent of $a\gamma$ applying Rule (\cref{ceq4hr00}) with respect to $n+1$, ${\mc L}_{n+1}$, and $S_{n+1}$;
${\mc L}_{n+2}={\mc L}_{n+1}$,
$S_{n+2}=S_{n+1}\cup \{C_{n+2}\}\subseteq \mi{GOrdCl}_{{\mc L}_{n+2}}=\mi{GOrdCl}_{{\mc L}_{n+1}}$.
Hence, $C_1,\dots,C_n,C_{n+1},C_{n+2}$, $C_\kappa\in \mi{GOrdCl}_{{\mc L}\cup \tilde{\mbb{W}}}$, $n+1>1$, is a deduction of $C_{n+2}$ from $S$ by order hyperresolution;
$C_{n+2}=a\gamma\geql \gz\vee \gz\gle a\gamma=a(x/u)\geql \gz\vee \gz\gle a(x/u)\in \mi{clo}^{\mc H}(S)$,
$a(x/u)\geql \gz\in \mbb{S}$ or $\gz\gle a(x/u)\in \mbb{S}$,
$a(x/u)\in \mi{atoms}(a(x/u)\geql \gz)\in \mi{atoms}(\mbb{S})$ or $a(x/u)\in \mi{atoms}(\gz\gle a(x/u))\in \mi{atoms}(\mbb{S})$;
$a(x/u)\in \mi{atoms}(\mbb{S})$;
(\ref{eq8n}) holds.

Case 2:
$Q=\exists$.
Then $Q x\, a=\exists x\, a\in \mi{qatoms}(S_n)\subseteq \mi{GQAtom}_{{\mc L}_n}$,
$\exists x\, a\in \mi{GConj}_{{\mc L}_n}$,
$a\in \mi{Atom}_{{\mc L}_n}$, $\mi{vars}(a)=\{x\}$,
$u\in \mi{GTerm}_{{\mc L}_n}$,
$x/u\in \mi{Subst}_{{\mc L}_n}$;
$x/u$ is applicable to $a$;
$a(x/u)\in \mi{GAtom}_{{\mc L}_n}$,
$a(x/u)\in \mi{GConj}_{{\mc L}_n}$;
${\mc L}_n$ is a reduct of ${\mc L}\cup \tilde{\mbb{W}}$;
$n+1>n\geq 1$.
We put 
$\gamma=x/u\in \mi{Subst}_{{\mc L}_n}$, $\mi{dom}(\gamma)=\mi{vars}(a)=\{x\}$; $\gamma$ is applicable to $a$; $a\gamma=a(x/u)\in \mi{GConj}_{{\mc L}_n}$,
$C_{n+1}=a\gamma\gleq \exists x\, a\in \mi{GOrdCl}_{{\mc L}_n}\subseteq \mi{GOrdCl}_{{\mc L}\cup \tilde{\mbb{W}}}$;
$C_{n+1}$ is an order $\exists$-quantification resolvent of $\exists x\, a$ applying Rule (\cref{ceq4hr2}) with respect to $n$, ${\mc L}_n$, and $S_n$;
${\mc L}_{n+1}={\mc L}_n$,
$S_{n+1}=S_n\cup \{C_{n+1}\}\subseteq \mi{GOrdCl}_{{\mc L}_{n+1}}=\mi{GOrdCl}_{{\mc L}_n}$.
Hence, $a\gamma=a(x/u)\in \mi{atoms}(C_{n+1})\subseteq \mi{atoms}(S_{n+1})\subseteq \mi{GAtom}_{{\mc L}_{n+1}}$,
$a\gamma\in \mi{GConj}_{{\mc L}_{n+1}}$;
${\mc L}_{n+1}={\mc L}_n$ is a reduct of ${\mc L}\cup \tilde{\mbb{W}}$;
$n+2>n+1>1$. 
We put
$C_{n+2}=a\gamma\geql \gz\vee \gz\gle a\gamma\in \mi{GOrdCl}_{{\mc L}_{n+1}}\subseteq \mi{GOrdCl}_{{\mc L}\cup \tilde{\mbb{W}}}$;
$C_{n+2}$ is an order $\gz$-dichotomy resolvent of $a\gamma$ applying Rule (\cref{ceq4hr00}) with respect to $n+1$, ${\mc L}_{n+1}$, and $S_{n+1}$;
${\mc L}_{n+2}={\mc L}_{n+1}$,
$S_{n+2}=S_{n+1}\cup \{C_{n+2}\}\subseteq \mi{GOrdCl}_{{\mc L}_{n+2}}=\mi{GOrdCl}_{{\mc L}_{n+1}}$.
Hence, $C_1,\dots,C_n,C_{n+1},C_{n+2}$, $C_\kappa\in \mi{GOrdCl}_{{\mc L}\cup \tilde{\mbb{W}}}$, $n+1>1$, is a deduction of $C_{n+2}$ from $S$ by order hyperresolution;
$C_{n+2}=a\gamma\geql \gz\vee \gz\gle a\gamma=a(x/u)\geql \gz\vee \gz\gle a(x/u)\in \mi{clo}^{\mc H}(S)$,
$a(x/u)\geql \gz\in \mbb{S}$ or $\gz\gle a(x/u)\in \mbb{S}$,
$a(x/u)\in \mi{atoms}(a(x/u)\geql \gz)\in \mi{atoms}(\mbb{S})$ or $a(x/u)\in \mi{atoms}(\gz\gle a(x/u))\in \mi{atoms}(\mbb{S})$;
$a(x/u)\in \mi{atoms}(\mbb{S})$;
(\ref{eq8n}) holds.

So, in both Cases 1 and 2, (\ref{eq8n}) holds.
\qed
\end{proof}

\subsection{Full proof of the statement (\ref{eq8o}) of Theorem \ref{T3}} 
\label{S7.20}

\begin{proof}
We get that $\forall x\, a\in \mi{qatoms}(\mbb{S})\subseteq \mi{qatoms}(\mi{clo}^{\mc H}(S))$,
$u\in {\mc U}_{\mf M}=\mi{GTerm}_{{\mc L}\cup \tilde{\mbb{W}}^*}$; 
by (\ref{eq8n}) for $\forall x\, a$, $a(x/u)\in \mi{atoms}(\mbb{S})\subseteq \mi{atoms}(\mi{clo}^{\mc H}(S))$;
$\{\forall x\, a,a(x/u)\}\subseteq \mi{atoms}(\mi{clo}^{\mc H}(S))\cup \mi{tcons}(\mi{clo}^{\mc H}(S))\cup \mi{qatoms}(\mi{clo}^{\mc H}(S))$;
by (\ref{eq8k}) for $\{\forall x\, a,a(x/u)\}$, 
there exist a deduction $C_1,\dots,C_n$, $C_\kappa\in \mi{GOrdCl}_{{\mc L}\cup \tilde{\mbb{W}}}$, $n\geq 1$, from $S$ by order hyperresolution,
an associated first-order language ${\mc L}_n$, $S_n\subseteq \mi{GOrdCl}_{{\mc L}_n}$ satisfying $\{\forall x\, a,a(x/u)\}\subseteq \mi{atoms}(S_n)\cup \mi{tcons}(S_n)\cup \mi{qatoms}(S_n)$;
$\forall x\, a\in \mi{qatoms}(S_n)\subseteq \mi{GQAtom}_{{\mc L}_n}$,
$\forall x\, a\in \mi{GConj}_{{\mc L}_n}$,
$a\in \mi{Atom}_{{\mc L}_n}$, $\mi{vars}(a)=\{x\}$,
$a(x/u)\in \mi{atoms}(S_n)\subseteq \mi{GAtom}_{{\mc L}_n}$,
$a(x/u)\in \mi{GConj}_{{\mc L}_n}$,
$\mi{funcs}(u)\subseteq \mi{funcs}(a(x/u))\subseteq \mi{Func}_{{\mc L}_n}$,
$u\in \mi{GTerm}_{{\mc L}_n}$;
${\mc L}_n$ is a reduct of ${\mc L}\cup \tilde{\mbb{W}}$;
$n+1>n\geq 1$.
We put 
$\gamma=x/u\in \mi{Subst}_{{\mc L}_n}$, $\mi{dom}(\gamma)=\mi{vars}(a)=\{x\}$; $\gamma$ is applicable to $a$; $a\gamma=a(x/u)\in \mi{GConj}_{{\mc L}_n}$,
$C_{n+1}=\forall x\, a\gleq a\gamma\in \mi{GOrdCl}_{{\mc L}_n}\subseteq \mi{GOrdCl}_{{\mc L}\cup \tilde{\mbb{W}}}$;
$C_{n+1}$ is an order $\forall$-quantification resolvent of $\forall x\, a$ applying Rule (\cref{ceq4hr1}) with respect to $n$, ${\mc L}_n$, and $S_n$;
${\mc L}_{n+1}={\mc L}_n$,
$S_{n+1}=S_n\cup \{C_{n+1}\}\subseteq \mi{GOrdCl}_{{\mc L}_{n+1}}=\mi{GOrdCl}_{{\mc L}_n}$.
Hence, $\forall x\, a\in \mi{qatoms}(S_n)\subseteq \mi{qatoms}(S_{n+1})\subseteq \mi{GQAtom}_{{\mc L}_{n+1}}$,
$\forall x\, a\in \mi{GConj}_{{\mc L}_{n+1}}$,
$a\gamma=a(x/u)\in \mi{atoms}(S_n)\subseteq \mi{atoms}(S_{n+1})$;
${\mc L}_{n+1}={\mc L}_n$ is a reduct of ${\mc L}\cup \tilde{\mbb{W}}$;
$n+2>n+1>1$. 
We put
$C_{n+2}=\forall x\, a\geql \gz\vee \gz\gle \forall x\, a\in \mi{GOrdCl}_{{\mc L}_{n+1}}\subseteq \mi{GOrdCl}_{{\mc L}\cup \tilde{\mbb{W}}}$;
$C_{n+2}$ is an order $\gz$-dichotomy resolvent of $\forall x\, a$ applying Rule (\cref{ceq4hr00}) with respect to $n+1$, ${\mc L}_{n+1}$, and $S_{n+1}$;
${\mc L}_{n+2}={\mc L}_{n+1}$,
$S_{n+2}=S_{n+1}\cup \{C_{n+2}\}\subseteq \mi{GOrdCl}_{{\mc L}_{n+2}}=\mi{GOrdCl}_{{\mc L}_{n+1}}$.
Hence, $a\gamma\in \mi{atoms}(S_{n+1})\subseteq \mi{atoms}(S_{n+2})\subseteq \mi{GAtom}_{{\mc L}_{n+2}}$,
$a\gamma\in \mi{GConj}_{{\mc L}_{n+2}}$;
${\mc L}_{n+2}={\mc L}_{n+1}$ is a reduct of ${\mc L}\cup \tilde{\mbb{W}}$;
$n+3>n+2>1$.
We put
$C_{n+3}=a\gamma\geql \gz\vee \gz\gle a\gamma\in \mi{GOrdCl}_{{\mc L}_{n+2}}\subseteq \mi{GOrdCl}_{{\mc L}\cup \tilde{\mbb{W}}}$;
$C_{n+3}$ is an order $\gz$-dichotomy resolvent of $a\gamma$ applying Rule (\cref{ceq4hr00}) with respect to $n+2$, ${\mc L}_{n+2}$, and $S_{n+2}$;
${\mc L}_{n+3}={\mc L}_{n+2}$,
$S_{n+3}=S_{n+2}\cup \{C_{n+3}\}\subseteq \mi{GOrdCl}_{{\mc L}_{n+3}}=\mi{GOrdCl}_{{\mc L}_{n+2}}$.
We get that $C_1,\dots,C_n,C_{n+1},C_{n+2},C_{n+3}$, $C_\kappa\in \mi{GOrdCl}_{{\mc L}\cup \tilde{\mbb{W}}}$, $n+3>1$, is a deduction from $S$ by order hyperresolution;
$C_{n+1}=\forall x\, a\gleq a\gamma,
 C_{n+2}=\forall x\, a\geql \gz\vee \gz\gle \forall x\, a,
 C_{n+3}=a\gamma\geql \gz\vee \gz\gle a\gamma\in S_{n+3}=\{C_1,\dots,C_{n+3}\}\subseteq \mi{clo}^{\mc H}(S)$,
$\forall x\, a\in \mi{qatoms}(\mbb{S})\subseteq \delta[\xi]=\mi{atoms}(\mbb{S})\cup \mi{qatoms}(\mbb{S})\subseteq \mi{dom}({\mc V})={\mc A}$,
$a\gamma=a(x/u)\in \mi{atoms}(\mbb{S})\subseteq \mi{dom}({\mc V})={\mc A}$,
$\forall x\, a, a\gamma\in \mi{GConj}_{{\mc A}^\gu}^{{\mc L}\cup \tilde{\mbb{W}}^*}=\mi{GConj}_{\mc A}^{{\mc L}\cup \tilde{\mbb{W}}^*}$,
${\mc A}^\gu=\mi{atoms}(\mbb{S})\cup \{\gu\}\cup (\mi{tcons}(\mbb{S})\cap \overline{C}_{\mc L})\cup \mi{qatoms}(\mbb{S})\subseteq
             \mi{GAtom}_{{\mc L}\cup \tilde{\mbb{W}}^*}\cup \{\gu\}\cup \overline{C}_{\mc L}\cup \mi{GQAtom}_{{\mc L}\cup \tilde{\mbb{W}}^*}$,
$\forall x\, a\gleq a\gamma\in \mi{GOrdLit}_{{\mc A}^\gu}^{{\mc L}\cup \tilde{\mbb{W}}^*}\subseteq
                               \mi{GOrdLit}_{\mi{GAtom}_{{\mc L}\cup \tilde{\mbb{W}}^*}\cup \{\gu\}\cup \overline{C}_{\mc L}\cup \mi{GQAtom}_{{\mc L}\cup \tilde{\mbb{W}}^*}}^{{\mc L}\cup \tilde{\mbb{W}}^*}$;
there does not exist a contradiction of $\mbb{S}$;
$\forall x\, a\gleq a\gamma\in \mbb{S}$,
either $\forall x\, a\geql \gz\in \mbb{S}$ or $\gz\gle \forall x\, a\in \mbb{S}$,
either $a\gamma\geql \gz\in \mbb{S}$ or $\gz\gle a\gamma\in \mbb{S}$,
$\{\forall x\, a\gleq a\gamma,\gz\gle \forall x\, a,a\gamma\geql \gz\}\not\subseteq \mbb{S}$;
either $\forall x\, a\geql \gz\in \mbb{S}$,
$\forall x\, a\geql \gz\in \langle \mbb{S}\rangle$,
${\mc V}(\forall x\, a)\overset{\text{(\ref{eq8ff}g)}}{=\!\!=} 0\leq {\mc V}(a\gamma)$;
or $\gz\gle \forall x\, a\in \mbb{S}$,
$\gz\gle a\gamma\in \mbb{S}$,
$\forall x\, a\neq a\gamma$,
$\forall x\, a, a\gamma\not\in \{\gz,\gu\}$,
$a\gamma\not\sqsubseteq \forall x\, a$;
$\forall x\, a\gleq a\gamma$ is not a contradiction or a tautology;
$\{\forall x\, a\gleq a\gamma\}\subseteq \mbb{S}$ is guarded with respect to $\mbb{S}$;
$\forall x\, a\gleq a\gamma\in \langle \mbb{S}\rangle$, 
$\forall x\, a\gleq a\gamma=\mi{reduced}(\forall x\, a\gleq a\gamma)\in \mi{clo}$,
${\mc V}(\forall x\, a)\underset{\text{(\ref{eq8ff}e)}}{\leq} {\mc V}(a\gamma)$;
${\mc V}(\forall x\, a)\leq {\mc V}(a\gamma)={\mc V}(a(x/u))$;
(\ref{eq8o}) holds.
\qed
\end{proof}

\subsection{Full proof of the statement (\ref{eq8oo}) of Theorem \ref{T3}} 
\label{S7.21}

\begin{proof}
We get that $\exists x\, a\in \mi{qatoms}(\mbb{S})\subseteq \mi{qatoms}(\mi{clo}^{\mc H}(S))$,
$u\in {\mc U}_{\mf M}=\mi{GTerm}_{{\mc L}\cup \tilde{\mbb{W}}^*}$; 
by (\ref{eq8n}) for $\exists x\, a$, $a(x/u)\in \mi{atoms}(\mbb{S})\subseteq \mi{atoms}(\mi{clo}^{\mc H}(S))$;
$\{\exists x\, a,a(x/u)\}\subseteq \mi{atoms}(\mi{clo}^{\mc H}(S))\cup \mi{tcons}(\mi{clo}^{\mc H}(S))\cup \mi{qatoms}(\mi{clo}^{\mc H}(S))$;
by (\ref{eq8k}) for $\{\exists x\, a,a(x/u)\}$, 
there exist a deduction $C_1,\dots,C_n$, $C_\kappa\in \mi{GOrdCl}_{{\mc L}\cup \tilde{\mbb{W}}}$, $n\geq 1$, from $S$ by order hyperresolution,
an associated first-order language ${\mc L}_n$, $S_n\subseteq \mi{GOrdCl}_{{\mc L}_n}$ satisfying $\{\exists x\, a,a(x/u)\}\subseteq \mi{atoms}(S_n)\cup \mi{tcons}(S_n)\cup \mi{qatoms}(S_n)$;
$\exists x\, a\in \mi{qatoms}(S_n)\subseteq \mi{GQAtom}_{{\mc L}_n}$,
$\exists x\, a\in \mi{GConj}_{{\mc L}_n}$,
$a\in \mi{Atom}_{{\mc L}_n}$, $\mi{vars}(a)=\{x\}$,
$a(x/u)\in \mi{atoms}(S_n)\subseteq \mi{GAtom}_{{\mc L}_n}$,
$a(x/u)\in \mi{GConj}_{{\mc L}_n}$,
$\mi{funcs}(u)\subseteq \mi{funcs}(a(x/u))\subseteq \mi{Func}_{{\mc L}_n}$,
$u\in \mi{GTerm}_{{\mc L}_n}$;
${\mc L}_n$ is a reduct of ${\mc L}\cup \tilde{\mbb{W}}$;
$n+1>n\geq 1$.
We put 
$\gamma=x/u\in \mi{Subst}_{{\mc L}_n}$, $\mi{dom}(\gamma)=\mi{vars}(a)=\{x\}$; $\gamma$ is applicable to $a$; $a\gamma=a(x/u)\in \mi{GConj}_{{\mc L}_n}$,
$C_{n+1}=a\gamma\gleq \exists x\, a\in \mi{GOrdCl}_{{\mc L}_n}\subseteq \mi{GOrdCl}_{{\mc L}\cup \tilde{\mbb{W}}}$;
$C_{n+1}$ is an order $\exists$-quantification resolvent of $\exists x\, a$ applying Rule (\cref{ceq4hr2}) with respect to $n$, ${\mc L}_n$, and $S_n$;
${\mc L}_{n+1}={\mc L}_n$,
$S_{n+1}=S_n\cup \{C_{n+1}\}\subseteq \mi{GOrdCl}_{{\mc L}_{n+1}}=\mi{GOrdCl}_{{\mc L}_n}$.
Hence, $\exists x\, a\in \mi{qatoms}(S_n)\subseteq \mi{qatoms}(S_{n+1})\subseteq \mi{GQAtom}_{{\mc L}_{n+1}}$,
$\exists x\, a\in \mi{GConj}_{{\mc L}_{n+1}}$,
$a\gamma=a(x/u)\in \mi{atoms}(S_n)\subseteq \mi{atoms}(S_{n+1})$;
${\mc L}_{n+1}={\mc L}_n$ is a reduct of ${\mc L}\cup \tilde{\mbb{W}}$;
$n+2>n+1>1$. 
We put
$C_{n+2}=\exists x\, a\geql \gz\vee \gz\gle \exists x\, a\in \mi{GOrdCl}_{{\mc L}_{n+1}}\subseteq \mi{GOrdCl}_{{\mc L}\cup \tilde{\mbb{W}}}$;
$C_{n+2}$ is an order $\gz$-dichotomy resolvent of $\exists x\, a$ applying Rule (\cref{ceq4hr00}) with respect to $n+1$, ${\mc L}_{n+1}$, and $S_{n+1}$;
${\mc L}_{n+2}={\mc L}_{n+1}$,
$S_{n+2}=S_{n+1}\cup \{C_{n+2}\}\subseteq \mi{GOrdCl}_{{\mc L}_{n+2}}=\mi{GOrdCl}_{{\mc L}_{n+1}}$.
Hence, $a\gamma\in \mi{atoms}(S_{n+1})\subseteq \mi{atoms}(S_{n+2})\subseteq \mi{GAtom}_{{\mc L}_{n+2}}$,
$a\gamma\in \mi{GConj}_{{\mc L}_{n+2}}$;
${\mc L}_{n+2}={\mc L}_{n+1}$ is a reduct of ${\mc L}\cup \tilde{\mbb{W}}$;
$n+3>n+2>1$.
We put
$C_{n+3}=a\gamma\geql \gz\vee \gz\gle a\gamma\in \mi{GOrdCl}_{{\mc L}_{n+2}}\subseteq \mi{GOrdCl}_{{\mc L}\cup \tilde{\mbb{W}}}$;
$C_{n+3}$ is an order $\gz$-dichotomy resolvent of $a\gamma$ applying Rule (\cref{ceq4hr00}) with respect to $n+2$, ${\mc L}_{n+2}$, and $S_{n+2}$;
${\mc L}_{n+3}={\mc L}_{n+2}$,
$S_{n+3}=S_{n+2}\cup \{C_{n+3}\}\subseteq \mi{GOrdCl}_{{\mc L}_{n+3}}=\mi{GOrdCl}_{{\mc L}_{n+2}}$.
We get that $C_1,\dots,C_n,C_{n+1},C_{n+2},C_{n+3}$, $C_\kappa\in \mi{GOrdCl}_{{\mc L}\cup \tilde{\mbb{W}}}$, $n+3>1$, is a deduction from $S$ by order hyperresolution;
$C_{n+1}=a\gamma\gleq \exists x\, a,
 C_{n+2}=\exists x\, a\geql \gz\vee \gz\gle \exists x\, a,
 C_{n+3}=a\gamma\geql \gz\vee \gz\gle a\gamma\in S_{n+3}=\{C_1,\dots,C_{n+3}\}\subseteq \mi{clo}^{\mc H}(S)$,
$\exists x\, a\in \mi{qatoms}(\mbb{S})\subseteq \mi{dom}({\mc V})={\mc A}$,
$a\gamma=a(x/u)\in \mi{atoms}(\mbb{S})\subseteq \delta[\xi]=\mi{atoms}(\mbb{S})\cup \mi{qatoms}(\mbb{S})\subseteq \mi{dom}({\mc V})={\mc A}$,
$\exists x\, a, a\gamma\in \mi{GConj}_{{\mc A}^\gu}^{{\mc L}\cup \tilde{\mbb{W}}^*}=\mi{GConj}_{\mc A}^{{\mc L}\cup \tilde{\mbb{W}}^*}$,
${\mc A}^\gu=\mi{atoms}(\mbb{S})\cup \{\gu\}\cup (\mi{tcons}(\mbb{S})\cap \overline{C}_{\mc L})\cup \mi{qatoms}(\mbb{S})\subseteq
             \mi{GAtom}_{{\mc L}\cup \tilde{\mbb{W}}^*}\cup \{\gu\}\cup \overline{C}_{\mc L}\cup \mi{GQAtom}_{{\mc L}\cup \tilde{\mbb{W}}^*}$,
$a\gamma\gleq \exists x\, a\in \mi{GOrdLit}_{{\mc A}^\gu}^{{\mc L}\cup \tilde{\mbb{W}}^*}\subseteq
                               \mi{GOrdLit}_{\mi{GAtom}_{{\mc L}\cup \tilde{\mbb{W}}^*}\cup \{\gu\}\cup \overline{C}_{\mc L}\cup \mi{GQAtom}_{{\mc L}\cup \tilde{\mbb{W}}^*}}^{{\mc L}\cup \tilde{\mbb{W}}^*}$;
there does not exist a contradiction of $\mbb{S}$;
$a\gamma\gleq \exists x\, a\in \mbb{S}$,
either $\exists x\, a\geql \gz\in \mbb{S}$ or $\gz\gle \exists x\, a\in \mbb{S}$,
either $a\gamma\geql \gz\in \mbb{S}$ or $\gz\gle a\gamma\in \mbb{S}$,
$\{a\gamma\gleq \exists x\, a,\gz\gle a\gamma,\exists x\, a\geql \gz\}\not\subseteq \mbb{S}$;
either $a\gamma\geql \gz\in \mbb{S}$,
$a\gamma\geql \gz\in \langle \mbb{S}\rangle$,
${\mc V}(a\gamma)\overset{\text{(\ref{eq8ff}g)}}{=\!\!=} 0\leq {\mc V}(\exists x\, a)$;
or $\gz\gle a\gamma\in \mbb{S}$,
$\gz\gle \exists x\, a\in \mbb{S}$,
$\exists x\, a\neq a\gamma$,
$\exists x\, a, a\gamma\not\in \{\gz,\gu\}$,
$\exists x\, a\not\sqsubseteq a\gamma$;
$a\gamma\gleq \exists x\, a$ is not a contradiction or a tautology;
$\{a\gamma\gleq \exists x\, a\}\subseteq \mbb{S}$ is guarded with respect to $\mbb{S}$;
$a\gamma\gleq \exists x\, a\in \langle \mbb{S}\rangle$, 
$a\gamma\gleq \exists x\, a=\mi{reduced}(a\gamma\gleq \exists x\, a)\in \mi{clo}$,
${\mc V}(a\gamma)\underset{\text{(\ref{eq8ff}e)}}{\leq} {\mc V}(\exists x\, a)$;
${\mc V}(a\gamma)={\mc V}(a(x/u))\leq {\mc V}(\exists x\, a)$;
(\ref{eq8oo}) holds.
\qed
\end{proof}

\subsection{Full proof of the statement (\ref{eq8p}) of Theorem \ref{T3}} 
\label{S7.22}

\begin{proof}
We get that $\forall x\, a\in \mi{qatoms}(\mbb{S})\subseteq \mi{qatoms}(\mi{clo}^{\mc H}(S))$,
$u\in {\mc U}_{\mf M}$; 
by (\ref{eq8n}) for $\forall x\, a$, $a(x/u)\in \mi{atoms}(\mbb{S})\subseteq \mi{atoms}(\mi{clo}^{\mc H}(S))$;
$\{\forall x\, a,a(x/u)\}\subseteq \mi{atoms}(\mi{clo}^{\mc H}(S))\cup \mi{tcons}(\mi{clo}^{\mc H}(S))\cup \mi{qatoms}(\mi{clo}^{\mc H}(S))$;
by (\ref{eq8k}) for $\{\forall x\, a,a(x/u)\}$, 
there exist a deduction $C_1,\dots,C_n$, $C_\kappa\in \mi{GOrdCl}_{{\mc L}\cup \tilde{\mbb{W}}}$, $n\geq 1$, from $S$ by order hyperresolution,
an associated first-order language ${\mc L}_n$, $S_n\subseteq \mi{GOrdCl}_{{\mc L}_n}$ satisfying $\{\forall x\, a,a(x/u)\}\subseteq \mi{atoms}(S_n)\cup \mi{tcons}(S_n)\cup \mi{qatoms}(S_n)$;
${\mc L}_n$ is a reduct of ${\mc L}\cup \tilde{\mbb{W}}$;
$\forall x\, a\in \mi{qatoms}(S_n)\subseteq \mi{GQAtom}_{{\mc L}_n}\subseteq \mi{GQAtom}_{{\mc L}\cup \tilde{\mbb{W}}}$,
$\forall x\, a\in \mi{GConj}_{{\mc L}_n}$,
$a\in \mi{Atom}_{{\mc L}_n}$, $\mi{vars}(a)=\{x\}$,
$a(x/u)\in \mi{atoms}(S_n)\subseteq \mi{GAtom}_{{\mc L}_n}\subseteq \mi{GAtom}_{{\mc L}\cup \tilde{\mbb{W}}}$,
$a(x/u)^r\in \mi{GConj}_{{\mc L}_n}$,
$a(x/u)^r\in \mi{GPow}_{{\mc L}\cup \tilde{\mbb{W}}}$,
$\forall x\, a\neq a(x/u)^r$,
$\tilde{w}_{(\pi_1^{-1}(\forall x\, a),\pi_2^{-1}(a(x/u)^r))}\in \tilde{\mbb{W}}\cap \mi{GTerm}_{{\mc L}_n\cup \{\tilde{w}_{(\pi_1^{-1}(\forall x\, a),\pi_2^{-1}(a(x/u)^r))}\}}$,
$n+1>n\geq 1$.
We put 
$\gamma=x/\tilde{w}_{(\pi_1^{-1}(\forall x\, a),\pi_2^{-1}(a(x/u)^r))}\in \mi{Subst}_{{\mc L}_n\cup \{\tilde{w}_{(\pi_1^{-1}(\forall x\, a),\pi_2^{-1}(a(x/u)^r))}\}}$, 
$\mi{dom}(\gamma)=\mi{vars}(a)=\{x\}$; $\gamma$ is applicable to $a$; $a\gamma\in \mi{GConj}_{{\mc L}_n\cup \{\tilde{w}_{(\pi_1^{-1}(\forall x\, a),\pi_2^{-1}(a(x/u)^r))}\}}$,
$C_{n+1}=a\gamma\gle a(x/u)^r\vee a(x/u)^r\gleq \forall x\, a\in \mi{GOrdCl}_{{\mc L}_n\cup \{\tilde{w}_{(\pi_1^{-1}(\forall x\, a),\pi_2^{-1}(a(x/u)^r))}\}}\subseteq \mi{GOrdCl}_{{\mc L}\cup \tilde{\mbb{W}}}$;
$C_{n+1}$ is an order $\forall$-witnessing resolvent of $\forall x\, a$ and $a(x/u)^r$ applying Rule (\cref{ceq4hr3}) with respect to $n$, ${\mc L}_n$, and $S_n$;
${\mc L}_{n+1}={\mc L}_n\cup \{\tilde{w}_{(\pi_1^{-1}(\forall x\, a),\pi_2^{-1}(a(x/u)^r))}\}$,
$S_{n+1}=S_n\cup \{C_{n+1}\}\subseteq \mi{GOrdCl}_{{\mc L}_{n+1}}=\mi{GOrdCl}_{{\mc L}_n\cup \{\tilde{w}_{(\pi_1^{-1}(\forall x\, a),\pi_2^{-1}(a(x/u)^r))}\}}$.
Hence, $\forall x\, a\in \mi{qatoms}(S_n)\subseteq \mi{qatoms}(S_{n+1})\subseteq \mi{GQAtom}_{{\mc L}_{n+1}}$,
$\forall x\, a\in \mi{GConj}_{{\mc L}_{n+1}}$,
$a(x/u)\in \mi{atoms}(S_n)\subseteq \mi{atoms}(S_{n+1})$;
${\mc L}_{n+1}={\mc L}_n\cup \{\tilde{w}_{(\pi_1^{-1}(\forall x\, a),\pi_2^{-1}(a(x/u)^r))}\}$ is a reduct of ${\mc L}\cup \tilde{\mbb{W}}$;
$n+2>n+1>1$. 
We put
$C_{n+2}=\forall x\, a\geql \gz\vee \gz\gle \forall x\, a\in \mi{GOrdCl}_{{\mc L}_{n+1}}\subseteq \mi{GOrdCl}_{{\mc L}\cup \tilde{\mbb{W}}}$;
$C_{n+2}$ is an order $\gz$-dichotomy resolvent of $\forall x\, a$ applying Rule (\cref{ceq4hr00}) with respect to $n+1$, ${\mc L}_{n+1}$, and $S_{n+1}$;
${\mc L}_{n+2}={\mc L}_{n+1}$,
$S_{n+2}=S_{n+1}\cup \{C_{n+2}\}\subseteq \mi{GOrdCl}_{{\mc L}_{n+2}}=\mi{GOrdCl}_{{\mc L}_{n+1}}$.
Hence, $a(x/u)\in \mi{atoms}(S_{n+1})\subseteq \mi{atoms}(S_{n+2})\subseteq \mi{GAtom}_{{\mc L}_{n+2}}$,
$a(x/u)\in \mi{GConj}_{{\mc L}_{n+2}}$;
${\mc L}_{n+2}={\mc L}_{n+1}$ is a reduct of ${\mc L}\cup \tilde{\mbb{W}}$;
$n+3>n+2>1$.
We put
$C_{n+3}=a(x/u)\geql \gz\vee \gz\gle a(x/u)\in \mi{GOrdCl}_{{\mc L}_{n+2}}\subseteq \mi{GOrdCl}_{{\mc L}\cup \tilde{\mbb{W}}}$;
$C_{n+3}$ is an order $\gz$-dichotomy resolvent of $a(x/u)$ applying Rule (\cref{ceq4hr00}) with respect to $n+2$, ${\mc L}_{n+2}$, and $S_{n+2}$;
${\mc L}_{n+3}={\mc L}_{n+2}$,
$S_{n+3}=S_{n+2}\cup \{C_{n+3}\}\subseteq \mi{GOrdCl}_{{\mc L}_{n+3}}=\mi{GOrdCl}_{{\mc L}_{n+2}}$.
We get that $C_1,\dots,C_n,C_{n+1},C_{n+2},C_{n+3}$, $C_\kappa\in \mi{GOrdCl}_{{\mc L}\cup \tilde{\mbb{W}}}$, $n+3>1$, is a deduction from $S$ by order hyperresolution;
$C_{n+1}=a\gamma\gle a(x/u)^r\vee a(x/u)^r\gleq \forall x\, a,
 C_{n+2}=\forall x\, a\geql \gz\vee \gz\gle \forall x\, a,
 C_{n+3}=a(x/u)\geql \gz\vee \gz\gle a(x/u)\in S_{n+3}=\{C_1,\dots,C_{n+3}\}\subseteq \mi{clo}^{\mc H}(S)$,
$\forall x\, a\in \mi{qatoms}(\mbb{S})$,
$a(x/u)\in \mi{atoms}(\mbb{S})$,
$\forall x\, a, a(x/u), a(x/u)^r\in \mi{GConj}_{{\mc A}^\gu}^{{\mc L}\cup \tilde{\mbb{W}}^*}=\mi{GConj}_{\mc A}^{{\mc L}\cup \tilde{\mbb{W}}^*}$,
${\mc A}^\gu=\mi{atoms}(\mbb{S})\cup \{\gu\}\cup (\mi{tcons}(\mbb{S})\cap \overline{C}_{\mc L})\cup \mi{qatoms}(\mbb{S})\subseteq
             \mi{GAtom}_{{\mc L}\cup \tilde{\mbb{W}}^*}\cup \{\gu\}\cup \overline{C}_{\mc L}\cup \mi{GQAtom}_{{\mc L}\cup \tilde{\mbb{W}}^*}$,
$\forall x\, a\gle a(x/u)^r, a(x/u)^r\gleq \forall x\, a\in \mi{GOrdLit}_{{\mc A}^\gu}^{{\mc L}\cup \tilde{\mbb{W}}^*}\subseteq
                                                            \mi{GOrdLit}_{\mi{GAtom}_{{\mc L}\cup \tilde{\mbb{W}}^*}\cup \{\gu\}\cup \overline{C}_{\mc L}\cup \mi{GQAtom}_{{\mc L}\cup \tilde{\mbb{W}}^*}}^{{\mc L}\cup \tilde{\mbb{W}}^*}$;
there does not exist a contradiction of $\mbb{S}$;
$\forall x\, a\gle a(x/u)^r\in \mbb{S}$,
$a\gamma\gle a(x/u)^r\in \mbb{S}$ or $a(x/u)^r\gleq \forall x\, a\in \mbb{S}$,
either $\forall x\, a\geql \gz\in \mbb{S}$ or $\gz\gle \forall x\, a\in \mbb{S}$,
either $a(x/u)\geql \gz\in \mbb{S}$ or $\gz\gle a(x/u)\in \mbb{S}$;
let $a(x/u)^r\gleq \forall x\, a\in \mbb{S}$,
$\{\forall x\, a\gle a(x/u)^r,a(x/u)\geql \gz\}\not\subseteq \mbb{S}$,
$\gz\gle a(x/u)\in \mbb{S}$,
$\{a(x/u)^r\gleq \forall x\, a,\gz\gle a(x/u),\forall x\, a\geql \gz\}\not\subseteq \mbb{S}$,
$\gz\gle \forall x\, a\in \mbb{S}$,
$\forall x\, a\neq a(x/u)$,
$\forall x\, a, a(x/u)^r\not\in \{\gz,\gu\}$,
$\forall x\, a\not\sqsubseteq a(x/u)^r$;
$\forall x\, a\gle a(x/u)^r$ and $a(x/u)^r\gleq \forall x\, a$ are not contradictions and tautologies;
$\{\forall x\, a\gle a(x/u)^r,a(x/u)^r\gleq \forall x\, a\}\subseteq \mbb{S}$ is guarded with respect to $\mbb{S}$;
$\forall x\, a\gle a(x/u)^r, a(x/u)^r\gleq \forall x\, a\in \langle \mbb{S}\rangle$;
$(\forall x\, a\gle a(x/u)^r)\mult (a(x/u)^r\gleq \forall x\, a)=(\forall x\, a\swedge a(x/u)^r)\gle (\forall x\, a\swedge a(x/u)^r)$ is a contradiction, 
which is a contradiction that there does not exist a contradiction of $\mbb{S}$;
$a\gamma\gle a(x/u)^r=a(x/\tilde{w}_{(\pi_1^{-1}(\forall x\, a),\pi_2^{-1}(a(x/u)^r))})\gle a(x/u)^r\in \mbb{S}$;
(\ref{eq8p}) holds.
\qed
\end{proof}

\subsection{Full proof of the statement (\ref{eq8pp}) of Theorem \ref{T3}} 
\label{S7.23}

\begin{proof}
We get that $\exists x\, a\in \mi{qatoms}(\mbb{S})\subseteq \mi{qatoms}(\mi{clo}^{\mc H}(S))$,
$u\in {\mc U}_{\mf M}$; 
by (\ref{eq8n}) for $\exists x\, a$, $a(x/u)\in \mi{atoms}(\mbb{S})\subseteq \mi{atoms}(\mi{clo}^{\mc H}(S))$;
$\{\exists x\, a,a(x/u)\}\subseteq \mi{atoms}(\mi{clo}^{\mc H}(S))\cup \mi{tcons}(\mi{clo}^{\mc H}(S))\cup \mi{qatoms}(\mi{clo}^{\mc H}(S))$;
by (\ref{eq8k}) for $\{\exists x\, a,a(x/u)\}$, 
there exist a deduction $C_1,\dots,C_n$, $C_\kappa\in \mi{GOrdCl}_{{\mc L}\cup \tilde{\mbb{W}}}$, $n\geq 1$, from $S$ by order hyperresolution,
an associated first-order language ${\mc L}_n$, $S_n\subseteq \mi{GOrdCl}_{{\mc L}_n}$ satisfying $\{\exists x\, a,a(x/u)\}\subseteq \mi{atoms}(S_n)\cup \mi{tcons}(S_n)\cup \mi{qatoms}(S_n)$;
${\mc L}_n$ is a reduct of ${\mc L}\cup \tilde{\mbb{W}}$;
$\exists x\, a\in \mi{qatoms}(S_n)\subseteq \mi{GQAtom}_{{\mc L}_n}\subseteq \mi{GQAtom}_{{\mc L}\cup \tilde{\mbb{W}}}$,
$\exists x\, a\in \mi{GConj}_{{\mc L}_n}$,
$a\in \mi{Atom}_{{\mc L}_n}$, $\mi{vars}(a)=\{x\}$,
$a(x/u)\in \mi{atoms}(S_n)\subseteq \mi{GAtom}_{{\mc L}_n}\subseteq \mi{GAtom}_{{\mc L}\cup \tilde{\mbb{W}}}$,
$a(x/u)^r\in \mi{GConj}_{{\mc L}_n}$,
$a(x/u)^r\in \mi{GPow}_{{\mc L}\cup \tilde{\mbb{W}}}$,
$\exists x\, a\neq a(x/u)^r$,
$\tilde{w}_{(\pi_1^{-1}(\exists x\, a),\pi_2^{-1}(a(x/u)^r))}\in \tilde{\mbb{W}}\cap \mi{GTerm}_{{\mc L}_n\cup \{\tilde{w}_{(\pi_1^{-1}(\exists x\, a),\pi_2^{-1}(a(x/u)^r))}\}}$,
$n+1>n\geq 1$.
We put 
$\gamma=x/\tilde{w}_{(\pi_1^{-1}(\exists x\, a),\pi_2^{-1}(a(x/u)^r))}\in \mi{Subst}_{{\mc L}_n\cup \{\tilde{w}_{(\pi_1^{-1}(\exists x\, a),\pi_2^{-1}(a(x/u)^r))}\}}$, 
$\mi{dom}(\gamma)=\mi{vars}(a)=\{x\}$; $\gamma$ is applicable to $a$; $a\gamma\in \mi{GConj}_{{\mc L}_n\cup \{\tilde{w}_{(\pi_1^{-1}(\exists x\, a),\pi_2^{-1}(a(x/u)^r))}\}}$,
$C_{n+1}=\exists x\, a\gleq a(x/u)^r\vee a(x/u)^r\gle a\gamma\in \mi{GOrdCl}_{{\mc L}_n\cup \{\tilde{w}_{(\pi_1^{-1}(\exists x\, a),\pi_2^{-1}(a(x/u)^r))}\}}\subseteq \mi{GOrdCl}_{{\mc L}\cup \tilde{\mbb{W}}}$;
$C_{n+1}$ is an order $\exists$-witnessing resolvent of $\exists x\, a$ and $a(x/u)^r$ applying Rule (\cref{ceq4hr4}) with respect to $n$, ${\mc L}_n$, and $S_n$;
${\mc L}_{n+1}={\mc L}_n\cup \{\tilde{w}_{(\pi_1^{-1}(\exists x\, a),\pi_2^{-1}(a(x/u)^r))}\}$,
$S_{n+1}=S_n\cup \{C_{n+1}\}\subseteq \mi{GOrdCl}_{{\mc L}_{n+1}}=\mi{GOrdCl}_{{\mc L}_n\cup \{\tilde{w}_{(\pi_1^{-1}(\exists x\, a),\pi_2^{-1}(a(x/u)^r))}\}}$.
Hence, $\exists x\, a\in \mi{qatoms}(S_n)\subseteq \mi{qatoms}(S_{n+1})\subseteq \mi{GQAtom}_{{\mc L}_{n+1}}$,
$\exists x\, a\in \mi{GConj}_{{\mc L}_{n+1}}$,
$a(x/u)\in \mi{atoms}(S_n)\subseteq \mi{atoms}(S_{n+1})$;
${\mc L}_{n+1}={\mc L}_n\cup \{\tilde{w}_{(\pi_1^{-1}(\exists x\, a),\pi_2^{-1}(a(x/u)^r))}\}$ is a reduct of ${\mc L}\cup \tilde{\mbb{W}}$;
$n+2>n+1>1$. 
We put
$C_{n+2}=\exists x\, a\geql \gz\vee \gz\gle \exists x\, a\in \mi{GOrdCl}_{{\mc L}_{n+1}}\subseteq \mi{GOrdCl}_{{\mc L}\cup \tilde{\mbb{W}}}$;
$C_{n+2}$ is an order $\gz$-dichotomy resolvent of $\exists x\, a$ applying Rule (\cref{ceq4hr00}) with respect to $n+1$, ${\mc L}_{n+1}$, and $S_{n+1}$;
${\mc L}_{n+2}={\mc L}_{n+1}$,
$S_{n+2}=S_{n+1}\cup \{C_{n+2}\}\subseteq \mi{GOrdCl}_{{\mc L}_{n+2}}=\mi{GOrdCl}_{{\mc L}_{n+1}}$.
Hence, $a(x/u)\in \mi{atoms}(S_{n+1})\subseteq \mi{atoms}(S_{n+2})\subseteq \mi{GAtom}_{{\mc L}_{n+2}}$,
$a(x/u)\in \mi{GConj}_{{\mc L}_{n+2}}$;
${\mc L}_{n+2}={\mc L}_{n+1}$ is a reduct of ${\mc L}\cup \tilde{\mbb{W}}$;
$n+3>n+2>1$.
We put
$C_{n+3}=a(x/u)\geql \gz\vee \gz\gle a(x/u)\in \mi{GOrdCl}_{{\mc L}_{n+2}}\subseteq \mi{GOrdCl}_{{\mc L}\cup \tilde{\mbb{W}}}$;
$C_{n+3}$ is an order $\gz$-dichotomy resolvent of $a(x/u)$ applying Rule (\cref{ceq4hr00}) with respect to $n+2$, ${\mc L}_{n+2}$, and $S_{n+2}$;
${\mc L}_{n+3}={\mc L}_{n+2}$,
$S_{n+3}=S_{n+2}\cup \{C_{n+3}\}\subseteq \mi{GOrdCl}_{{\mc L}_{n+3}}=\mi{GOrdCl}_{{\mc L}_{n+2}}$.
We get that $C_1,\dots,C_n,C_{n+1},C_{n+2},C_{n+3}$, $C_\kappa\in \mi{GOrdCl}_{{\mc L}\cup \tilde{\mbb{W}}}$, $n+3>1$, is a deduction from $S$ by order hyperresolution;
$C_{n+1}=\exists x\, a\gleq a(x/u)^r\vee a(x/u)^r\gle a\gamma,
 C_{n+2}=\exists x\, a\geql \gz\vee \gz\gle \exists x\, a,
 C_{n+3}=a(x/u)\geql \gz\vee \gz\gle a(x/u)\in S_{n+3}=\{C_1,\dots,C_{n+3}\}\subseteq \mi{clo}^{\mc H}(S)$,
$\exists x\, a\in \mi{qatoms}(\mbb{S})$,
$a(x/u)\in \mi{atoms}(\mbb{S})$,
$\exists x\, a, a(x/u), a(x/u)^r\in \mi{GConj}_{{\mc A}^\gu}^{{\mc L}\cup \tilde{\mbb{W}}^*}=\mi{GConj}_{\mc A}^{{\mc L}\cup \tilde{\mbb{W}}^*}$,
${\mc A}^\gu=\mi{atoms}(\mbb{S})\cup \{\gu\}\cup (\mi{tcons}(\mbb{S})\cap \overline{C}_{\mc L})\cup \mi{qatoms}(\mbb{S})\subseteq
             \mi{GAtom}_{{\mc L}\cup \tilde{\mbb{W}}^*}\cup \{\gu\}\cup \overline{C}_{\mc L}\cup \mi{GQAtom}_{{\mc L}\cup \tilde{\mbb{W}}^*}$,
$a(x/u)^r\gle \exists x\, a, \exists x\, a\gleq a(x/u)^r\in \mi{GOrdLit}_{{\mc A}^\gu}^{{\mc L}\cup \tilde{\mbb{W}}^*}\subseteq
                                                            \mi{GOrdLit}_{\mi{GAtom}_{{\mc L}\cup \tilde{\mbb{W}}^*}\cup \{\gu\}\cup \overline{C}_{\mc L}\cup \mi{GQAtom}_{{\mc L}\cup \tilde{\mbb{W}}^*}}^{{\mc L}\cup \tilde{\mbb{W}}^*}$;
there does not exist a contradiction of $\mbb{S}$;
$a(x/u)^r\gle \exists x\, a\in \mbb{S}$,
$\exists x\, a\gleq a(x/u)^r\in \mbb{S}$ or $a(x/u)^r\gle a\gamma\in \mbb{S}$,
either $\exists x\, a\geql \gz\in \mbb{S}$ or $\gz\gle \exists x\, a\in \mbb{S}$,
either $a(x/u)\geql \gz\in \mbb{S}$ or $\gz\gle a(x/u)\in \mbb{S}$;
let $\exists x\, a\gleq a(x/u)^r\in \mbb{S}$,
$\{a(x/u)^r\gle \exists x\, a,\exists x\, a\geql \gz\}\not\subseteq \mbb{S}$,
$\gz\gle \exists x\, a\in \mbb{S}$,
$\{\exists x\, a\gleq a(x/u)^r,\gz\gle \exists x\, a,a(x/u)\geql \gz\}\not\subseteq \mbb{S}$,
$\gz\gle a(x/u)\in \mbb{S}$,
$\exists x\, a\neq a(x/u)$,
$\exists x\, a, a(x/u)^r\not\in \{\gz,\gu\}$,
$a(x/u)^r\not\sqsubseteq \exists x\, a$;
$a(x/u)^r\gle \exists x\, a$ and $\exists x\, a\gleq a(x/u)^r$ are not contradictions and tautologies;
$\{a(x/u)^r\gle \exists x\, a,\exists x\, a\gleq a(x/u)^r\}\subseteq \mbb{S}$ is guarded with respect to $\mbb{S}$;
$a(x/u)^r\gle \exists x\, a, \exists x\, a\gleq a(x/u)^r\in \langle \mbb{S}\rangle$;
$(a(x/u)^r\gle \exists x\, a)\mult (\exists x\, a\gleq a(x/u)^r)=(\exists x\, a\swedge a(x/u)^r)\gle (\exists x\, a\swedge a(x/u)^r)$ is a contradiction, 
which is a contradiction that there does not exist a contradiction of $\mbb{S}$;
$a(x/u)^r\gle a\gamma=a(x/u)^r\gle a(x/\tilde{w}_{(\pi_1^{-1}(\exists x\, a),\pi_2^{-1}(a(x/u)^r))})\in \mbb{S}$;
(\ref{eq8pp}) holds.
\qed
\end{proof}

\subsection{Full proof of the statement (\ref{eq8q}) of Theorem \ref{T3}} 
\label{S7.24}

\begin{proof}
We get that $\forall x\, a\in \mi{qatoms}(\mbb{S})\subseteq \delta[\xi]=\mi{atoms}(\mbb{S})\cup \mi{qatoms}(\mbb{S})\subseteq \mi{dom}({\mc V})={\mc A}$;
for all $u\in {\mc U}_{\mf M}$, 
by (\ref{eq8n}) for $\forall x\, a$ and $u$, $a(x/u)\in \mi{atoms}(\mbb{S})\subseteq \mi{dom}({\mc V})={\mc A}$;
by (\ref{eq8o}) for $\forall x\, a$ and $u$, ${\mc V}(\forall x\, a)\leq {\mc V}(a(x/u))$;
${\mc V}(\forall x\, a)\leq \bigfwedge_{u\in {\mc U}_{\mf M}} {\mc V}(a(x/u))$.
We distinguish two cases for ${\mc V}(\forall x\, a)$.

Case 1:
There exists $u^*\in {\mc U}_{\mf M}$ such that ${\mc V}(\forall x\, a)={\mc V}(a(x/u^*))$.
Then $\forall x\, a\in \mi{dom}({\mc V})$;
for all $u\in {\mc U}_{\mf M}$, $a(x/u)\in \mi{dom}({\mc V})$;
$a(x/u^*)\in \mi{dom}({\mc V})$,
${\mc V}(\forall x\, a)\leq \bigfwedge_{u\in {\mc U}_{\mf M}} {\mc V}(a(x/u))$,
$\bigfwedge_{u\in {\mc U}_{\mf M}} {\mc V}(a(x/u))\leq {\mc V}(\forall x\, a)={\mc V}(a(x/u^*))$,
${\mc V}(\forall x\, a)=\bigfwedge_{u\in {\mc U}_{\mf M}} {\mc V}(a(x/u))$.

Case 2:
For all $u\in {\mc U}_{\mf M}$, ${\mc V}(\forall x\, a)<{\mc V}(a(x/u))$.
Then $\forall x\, a\in \mi{qatoms}(\mbb{S})\subseteq \mi{dom}({\mc V})$;
for all $u\in {\mc U}_{\mf M}$, $a(x/u)\in \mi{dom}({\mc V})$;
$\mi{cn}^*\in {\mc U}_{\mf M}$,
by (\ref{eq8n}) for $\forall x\, a$ and $\mi{cn}^*$, $a(x/\mi{cn}^*)\in \mi{atoms}(\mbb{S})\subseteq \delta[\xi]\subseteq \mi{dom}({\mc V})$;
${\mc V}(\forall x\, a)<{\mc V}(a(x/\mi{cn}^*))\in (0,1]$,
$\forall x\, a, a(x/\mi{cn}^*)\in \mi{GConj}_{{\mc A}^\gu}^{{\mc L}\cup \tilde{\mbb{W}}^*}=\mi{GConj}_{\mc A}^{{\mc L}\cup \tilde{\mbb{W}}^*}$,
$\forall x\, a\neq a(x/\mi{cn}^*)$,
$(\mi{atoms}(\forall x\, a)\cup \mi{tcons}(\forall x\, a)\cup \mi{qatoms}(\forall x\, a))\cap (\mi{atoms}(a(x/\mi{cn}^*))\cup \mi{tcons}(a(x/\mi{cn}^*))\cup \mi{qatoms}(a(x/\mi{cn}^*)))=
 \{\forall x\, a\}\cap \{a(x/\mi{cn}^*)\}=\emptyset$,
$\forall x\, a\not\in \mi{GConj}_{\mi{tcons}(S)\cap \overline{C}_{\mc L}}^{\mc L}$;
by (\ref{eq8l}b) for $a(x/\mi{cn}^*)$ and $\forall x\, a$, either $a(x/\mi{cn}^*)\gleq \forall x\, a\in \mbb{S}$ or $\forall x\, a\gle a(x/\mi{cn}^*)\in \mbb{S}$;
either $a(x/\mi{cn}^*)\gleq \forall x\, a\in \mbb{S}$,
${\mc A}^\gu=\mi{atoms}(\mbb{S})\cup \{\gu\}\cup (\mi{tcons}(\mbb{S})\cap \overline{C}_{\mc L})\cup \mi{qatoms}(\mbb{S})\subseteq
             \mi{GAtom}_{{\mc L}\cup \tilde{\mbb{W}}^*}\cup \{\gu\}\cup \overline{C}_{\mc L}\cup \mi{GQAtom}_{{\mc L}\cup \tilde{\mbb{W}}^*}$,
$a(x/\mi{cn}^*)\gleq \forall x\, a\in \mi{GOrdLit}_{{\mc A}^\gu}^{{\mc L}\cup \tilde{\mbb{W}}^*}\subseteq
                                      \mi{GOrdLit}_{\mi{GAtom}_{{\mc L}\cup \tilde{\mbb{W}}^*}\cup \{\gu\}\cup \overline{C}_{\mc L}\cup \mi{GQAtom}_{{\mc L}\cup \tilde{\mbb{W}}^*}}^{{\mc L}\cup \tilde{\mbb{W}}^*}$;
by (\ref{eq8az}) for $\forall x\, a$, either $\forall x\, a\geql \gz\in \mbb{S}$ or $\gz\gle \forall x\, a\in \mbb{S}$;
by (\ref{eq8az}) for $a(x/\mi{cn}^*)$, either $a(x/\mi{cn}^*)\geql \gz\in \mbb{S}$ or $\gz\gle a(x/\mi{cn}^*)\in \mbb{S}$;
there does not exist a contradiction of $\mbb{S}$;
$\{a(x/\mi{cn}^*)\gleq \forall x\, a,\gz\gle a(x/\mi{cn}^*),\forall x\, a\geql \gz\}\not\subseteq \mbb{S}$;
either $a(x/\mi{cn}^*)\geql \gz\in \mbb{S}$,
$a(x/\mi{cn}^*)\geql \gz\in \langle \mbb{S}\rangle$,
${\mc V}(a(x/\mi{cn}^*))\overset{\text{(\ref{eq8ff}g)}}{=\!\!=} 0$, which is a contradiction with ${\mc V}(a(x/\mi{cn}^*))\in (0,1]$;
or $\gz\gle a(x/\mi{cn}^*)\in \mbb{S}$,
$\gz\gle \forall x\, a\in \mbb{S}$,
$\forall x\, a\neq a(x/\mi{cn}^*)$,
$\forall x\, a, a(x/\mi{cn}^*)\not\in \{\gz,\gu\}$,
$\forall x\, a\not\sqsubseteq a(x/\mi{cn}^*)$;
$a(x/\mi{cn}^*)\gleq \forall x\, a$ is not a contradiction or a tautology;
$\{a(x/\mi{cn}^*)\gleq \forall x\, a\}\subseteq \mbb{S}$ is guarded with respect to $\mbb{S}$;
$a(x/\mi{cn}^*)\gleq \forall x\, a\in \langle \mbb{S}\rangle$,
$a(x/\mi{cn}^*)\gleq \forall x\, a=\mi{reduced}(a(x/\mi{cn}^*)\gleq \forall x\, a)\in \mi{clo}$,
${\mc V}(a(x/\mi{cn}^*))\underset{\text{(\ref{eq8ff}e)}}{\leq} {\mc V}(\forall x\, a)$, which is a contradiction with ${\mc V}(\forall x\, a)<{\mc V}(a(x/\mi{cn}^*))$;
or $\forall x\, a\gle a(x/\mi{cn}^*)\in \mbb{S}$;
$\forall x\, a\gle a(x/\mi{cn}^*)\in \mbb{S}$,
$\forall x\, a\in \mi{qatoms}(\mbb{S})\subseteq \mi{GQAtom}_{{\mc L}\cup \tilde{\mbb{W}}^*}$,
$a(x/\mi{cn}^*)\in \mi{atoms}(\mbb{S})\subseteq \mi{GAtom}_{{\mc L}\cup \tilde{\mbb{W}}^*}$,
$a(x/\mi{cn}^*)\in \mi{GPow}_{{\mc L}\cup \tilde{\mbb{W}}^*}$;
by (\ref{eq8p}) for $\mi{cn}^*$ and $1$, $a(x/\tilde{w}_{(\pi_1^{-1}(\forall x\, a),\pi_2^{-1}(a(x/\mi{cn}^*)))})\gle a(x/\mi{cn}^*)\in \mbb{S}$;
$\tilde{w}_{(\pi_1^{-1}(\forall x\, a),\pi_2^{-1}(a(x/\mi{cn}^*)))}\in \tilde{\mbb{W}}$,
$\tilde{w}_{(\pi_1^{-1}(\forall x\, a),\pi_2^{-1}(a(x/\mi{cn}^*)))}\in \mi{funcs}(a(x/\tilde{w}_{(\pi_1^{-1}(\forall x\, a),\pi_2^{-1}(a(x/\mi{cn}^*)))})\gle a(x/\mi{cn}^*))\subseteq \mi{funcs}(\mbb{S})$,
$\tilde{w}_{(\pi_1^{-1}(\forall x\, a),\pi_2^{-1}(a(x/\mi{cn}^*)))}\in \tilde{\mbb{W}}^*\subseteq {\mc U}_{\mf M}$;
by (\ref{eq8n}) for $\forall x\, a$ and $\tilde{w}_{(\pi_1^{-1}(\forall x\, a),\pi_2^{-1}(a(x/\mi{cn}^*)))}$, 
$a(x/\tilde{w}_{(\pi_1^{-1}(\forall x\, a),\pi_2^{-1}(a(x/\mi{cn}^*)))})\in \mi{atoms}(\mbb{S})\subseteq \delta[\xi]\subseteq \mi{dom}({\mc V})$;
${\mc V}(\forall x\, a)<{\mc V}(a(x/\tilde{w}_{(\pi_1^{-1}(\forall x\, a),\pi_2^{-1}(a(x/\mi{cn}^*)))}))\in (0,1]$,
$a(x/\tilde{w}_{(\pi_1^{-1}(\forall x\, a),\pi_2^{-1}(a(x/\mi{cn}^*)))})\in \mi{GConj}_{{\mc A}^\gu}^{{\mc L}\cup \tilde{\mbb{W}}^*}=\mi{GConj}_{\mc A}^{{\mc L}\cup \tilde{\mbb{W}}^*}$,
$a(x/\tilde{w}_{(\pi_1^{-1}(\forall x\, a),\pi_2^{-1}(a(x/\mi{cn}^*)))})\gle a(x/\mi{cn}^*)\in \mi{GOrdLit}_{{\mc A}^\gu}^{{\mc L}\cup \tilde{\mbb{W}}^*}\subseteq
                                                                                               \mi{GOrdLit}_{\mi{GAtom}_{{\mc L}\cup \tilde{\mbb{W}}^*}\cup \{\gu\}\cup \overline{C}_{\mc L}\cup \mi{GQAtom}_{{\mc L}\cup \tilde{\mbb{W}}^*}}^{{\mc L}\cup \tilde{\mbb{W}}^*}$;
by (\ref{eq8az}) for $a(x/\tilde{w}_{(\pi_1^{-1}(\forall x\, a),\pi_2^{-1}(a(x/\mi{cn}^*)))})$, 
either $a(x/\tilde{w}_{(\pi_1^{-1}(\forall x\, a),\pi_2^{-1}(a(x/\mi{cn}^*)))})\geql \gz\in \mbb{S}$ or $\gz\gle a(x/\tilde{w}_{(\pi_1^{-1}(\forall x\, a),\pi_2^{-1}(a(x/\mi{cn}^*)))})\in \mbb{S}$;
$\{a(x/\tilde{w}_{(\pi_1^{-1}(\forall x\, a),\pi_2^{-1}(a(x/\mi{cn}^*)))})\gle a(x/\mi{cn}^*),a(x/\mi{cn}^*)\geql \gz\}\not\subseteq \mbb{S}$,
$\gz\gle a(x/\mi{cn}^*)\in \mbb{S}$;
either\linebreak[4] $a(x/\tilde{w}_{(\pi_1^{-1}(\forall x\, a),\pi_2^{-1}(a(x/\mi{cn}^*)))})\geql \gz\in \mbb{S}$,
$a(x/\tilde{w}_{(\pi_1^{-1}(\forall x\, a),\pi_2^{-1}(a(x/\mi{cn}^*)))})\geql \gz\in \langle \mbb{S}\rangle$,
${\mc V}(a(x/\tilde{w}_{(\pi_1^{-1}(\forall x\, a),\pi_2^{-1}(a(x/\mi{cn}^*)))}))\overset{\text{(\ref{eq8ff}g)}}{=\!\!=} 0$, 
which is a contradiction with ${\mc V}(a(x/\tilde{w}_{(\pi_1^{-1}(\forall x\, a),\pi_2^{-1}(a(x/\mi{cn}^*)))}))\in (0,1]$;   
or $\gz\gle a(x/\tilde{w}_{(\pi_1^{-1}(\forall x\, a),\pi_2^{-1}(a(x/\mi{cn}^*)))})\in \mbb{S}$;
$\gz\gle a(x/\tilde{w}_{(\pi_1^{-1}(\forall x\, a),\pi_2^{-1}(a(x/\mi{cn}^*)))})\in \mbb{S}$,
$\mi{cn}^*\in \mi{Func}_{\mc L}$,
$\{\mi{cn}^*\}\cap \{\tilde{w}_{(\pi_1^{-1}(\forall x\, a),\pi_2^{-1}(a(x/\mi{cn}^*)))}\}=\mi{Func}_{\mc L}\cap \tilde{\mbb{W}}=\emptyset$,
$\mi{cn}^*\neq \tilde{w}_{(\pi_1^{-1}(\forall x\, a),\pi_2^{-1}(a(x/\mi{cn}^*)))}$,
$\mi{vars}(a)=\{x\}$,
$a(x/\mi{cn}^*)\neq a(x/\tilde{w}_{(\pi_1^{-1}(\forall x\, a),\pi_2^{-1}(a(x/\mi{cn}^*)))})$,\linebreak[4]
$a(x/\mi{cn}^*), a(x/\tilde{w}_{(\pi_1^{-1}(\forall x\, a),\pi_2^{-1}(a(x/\mi{cn}^*)))})\not\in \{\gz,\gu\}$,
$a(x/\tilde{w}_{(\pi_1^{-1}(\forall x\, a),\pi_2^{-1}(a(x/\mi{cn}^*)))})\not\sqsubseteq a(x/\mi{cn}^*)$;\linebreak[4]
$a(x/\tilde{w}_{(\pi_1^{-1}(\forall x\, a),\pi_2^{-1}(a(x/\mi{cn}^*)))})\gle a(x/\mi{cn}^*)$ is not a contradiction or a tautology;
$\{a(x/\tilde{w}_{(\pi_1^{-1}(\forall x\, a),\pi_2^{-1}(a(x/\mi{cn}^*)))})\gle a(x/\mi{cn}^*)\}\subseteq \mbb{S}$ is guarded with respect to $\mbb{S}$;
$a(x/\tilde{w}_{(\pi_1^{-1}(\forall x\, a),\pi_2^{-1}(a(x/\mi{cn}^*)))})\gle a(x/\mi{cn}^*)\in \langle \mbb{S}\rangle$,\linebreak[4]
$a(x/\tilde{w}_{(\pi_1^{-1}(\forall x\, a),\pi_2^{-1}(a(x/\mi{cn}^*)))})\gle a(x/\mi{cn}^*)=\mi{reduced}(a(x/\tilde{w}_{(\pi_1^{-1}(\forall x\, a),\pi_2^{-1}(a(x/\mi{cn}^*)))})\gle a(x/\mi{cn}^*))\in \mi{clo}$,
\begin{equation*}
{\mc V}(\forall x\, a)\leq \bigfwedge_{u\in {\mc U}_{\mf M}} {\mc V}(a(x/u))\leq {\mc V}(a(x/\tilde{w}_{(\pi_1^{-1}(\forall x\, a),\pi_2^{-1}(a(x/\mi{cn}^*)))}))\underset{\text{(\ref{eq8ff}f)}}{<} 
{\mc V}(a(x/\mi{cn}^*)),
\end{equation*}
${\mc V}(\forall x\, a), \bigfwedge_{u\in {\mc U}_{\mf M}} {\mc V}(a(x/u))\in [0,1)$,
${\mc V}(a(x/\tilde{w}_{(\pi_1^{-1}(\forall x\, a),\pi_2^{-1}(a(x/\mi{cn}^*)))}))\in (0,1)$.
We get three cases for ${\mc V}(\forall x\, a)$ and $\bigfwedge_{u\in {\mc U}_{\mf M}} {\mc V}(a(x/u))$.

Case 2.1:
${\mc V}(\forall x\, a)=\bigfwedge_{u\in {\mc U}_{\mf M}} {\mc V}(a(x/u))$.

Case 2.2:
${\mc V}(\forall x\, a)=0<\bigfwedge_{u\in {\mc U}_{\mf M}} {\mc V}(a(x/u))\leq {\mc V}(a(x/\tilde{w}_{(\pi_1^{-1}(\forall x\, a),\pi_2^{-1}(a(x/\mi{cn}^*)))}))<1$.
Then $\forall x\, a\in \mi{qatoms}(\mbb{S})\subseteq \delta[\xi]\subseteq \mi{dom}({\mc V})$;
for all $u\in {\mc U}_{\mf M}$, $a(x/u)\in \mi{dom}({\mc V})$;
$a(x/\tilde{w}_{(\pi_1^{-1}(\forall x\, a),\pi_2^{-1}(a(x/\mi{cn}^*)))})\in \mi{atoms}(\mbb{S})\subseteq \mi{dom}({\mc V})$,
$\bigfwedge_{u\in {\mc U}_{\mf M}} {\mc V}(a(x/u)), {\mc V}(a(x/\tilde{w}_{(\pi_1^{-1}(\forall x\, a),\pi_2^{-1}(a(x/\mi{cn}^*)))}))\in (0,1)$;
there exists $w_e^*\in \mbb{R}^+$ satisfying $\bigfwedge_{u\in {\mc U}_{\mf M}} {\mc V}(a(x/u))={\mc V}(a(x/\tilde{w}_{(\pi_1^{-1}(\forall x\, a),\pi_2^{-1}(a(x/\mi{cn}^*)))}))^{w_e^*}\in (0,1)$;
there exists $q_e^*\in \mbb{Q}^+$ satisfying $w_e^*<q_e^*$;
$a(x/\tilde{w}_{(\pi_1^{-1}(\forall x\, a),\pi_2^{-1}(a(x/\mi{cn}^*)))})^{q_e^*}\in \mi{GConj}_{{\mc A}^\gu}^{{\mc L}\cup \tilde{\mbb{W}}^*}=\mi{GConj}_{\mc A}^{{\mc L}\cup \tilde{\mbb{W}}^*}$,
$\mi{atoms}(a(x/\tilde{w}_{(\pi_1^{-1}(\forall x\, a),\pi_2^{-1}(a(x/\mi{cn}^*)))})^{q_e^*})\cup \mi{qatoms}(a(x/\tilde{w}_{(\pi_1^{-1}(\forall x\, a),\pi_2^{-1}(a(x/\mi{cn}^*)))})^{q_e^*})=
 \{a(x/\tilde{w}_{(\pi_1^{-1}(\forall x\, a),\pi_2^{-1}(a(x/\mi{cn}^*)))})\}\subseteq \mi{dom}({\mc V})$,
$\forall x\, a\neq a(x/\tilde{w}_{(\pi_1^{-1}(\forall x\, a),\pi_2^{-1}(a(x/\mi{cn}^*)))})$,
$(\mi{atoms}(\forall x\, a)\cup \mi{tcons}(\forall x\, a)\cup \mi{qatoms}(\forall x\, a))\cap 
 (\mi{atoms}(a(x/\tilde{w}_{(\pi_1^{-1}(\forall x\, a),\pi_2^{-1}(a(x/\mi{cn}^*)))})^{q_e^*})\cup 
  \mi{tcons}(a(x/\tilde{w}_{(\pi_1^{-1}(\forall x\, a),\pi_2^{-1}(a(x/\mi{cn}^*)))})^{q_e^*})\cup\linebreak[4]
  \mi{qatoms}(a(x/\tilde{w}_{(\pi_1^{-1}(\forall x\, a),\pi_2^{-1}(a(x/\mi{cn}^*)))})^{q_e^*}))=
 \{\forall x\, a\}\cap \{a(x/\tilde{w}_{(\pi_1^{-1}(\forall x\, a),\pi_2^{-1}(a(x/\mi{cn}^*)))})\}=\emptyset$,
$\forall x\, a\not\in \mi{GConj}_{\mi{tcons}(S)\cap \overline{C}_{\mc L}}^{\mc L}$;
by (\ref{eq8l}b) for $a(x/\tilde{w}_{(\pi_1^{-1}(\forall x\, a),\pi_2^{-1}(a(x/\mi{cn}^*)))})^{q_e^*}$ and $\forall x\, a$,
either $a(x/\tilde{w}_{(\pi_1^{-1}(\forall x\, a),\pi_2^{-1}(a(x/\mi{cn}^*)))})^{q_e^*}\gleq \forall x\, a\in \mbb{S}$ or $\forall x\, a\gle a(x/\tilde{w}_{(\pi_1^{-1}(\forall x\, a),\pi_2^{-1}(a(x/\mi{cn}^*)))})^{q_e^*}\in \mbb{S}$;
either $a(x/\tilde{w}_{(\pi_1^{-1}(\forall x\, a),\pi_2^{-1}(a(x/\mi{cn}^*)))})^{q_e^*}\gleq \forall x\, a\in \mbb{S}$;
there does not exist a contradiction of $\mbb{S}$;
$\{a(x/\tilde{w}_{(\pi_1^{-1}(\forall x\, a),\pi_2^{-1}(a(x/\mi{cn}^*)))})^{q_e^*}\gleq \forall x\, a,\gz\gle a(x/\tilde{w}_{(\pi_1^{-1}(\forall x\, a),\pi_2^{-1}(a(x/\mi{cn}^*)))}),\forall x\, a\geql \gz\}\not\subseteq \mbb{S}$,
$\gz\gle a(x/\tilde{w}_{(\pi_1^{-1}(\forall x\, a),\pi_2^{-1}(a(x/\mi{cn}^*)))})\in \mbb{S}$,
either $\forall x\, a\geql \gz\in \mbb{S}$ or $\gz\gle \forall x\, a\in \mbb{S}$,
$\gz\gle \forall x\, a\in \mbb{S}$,
$\gz\gle \forall x\, a\in \langle \mbb{S}\rangle$,
${\mc V}(\forall x\, a)\underset{\text{(\ref{eq8ff}h)}}{\in} (0,1]$, which is a contradiction with ${\mc V}(\forall x\, a)=0$;
or $\forall x\, a\gle a(x/\tilde{w}_{(\pi_1^{-1}(\forall x\, a),\pi_2^{-1}(a(x/\mi{cn}^*)))})^{q_e^*}\in \mbb{S}$;
$\forall x\, a\gle a(x/\tilde{w}_{(\pi_1^{-1}(\forall x\, a),\pi_2^{-1}(a(x/\mi{cn}^*)))})^{q_e^*}\in \mbb{S}$,
$\tilde{w}_{(\pi_1^{-1}(\forall x\, a),\pi_2^{-1}(a(x/\mi{cn}^*)))}\in {\mc U}_{\mf M}$,
$a(x/\tilde{w}_{(\pi_1^{-1}(\forall x\, a),\pi_2^{-1}(a(x/\mi{cn}^*)))})\in \mi{atoms}(\mbb{S})\subseteq \mi{GAtom}_{{\mc L}\cup \tilde{\mbb{W}}^*}$,
$a(x/\tilde{w}_{(\pi_1^{-1}(\forall x\, a),\pi_2^{-1}(a(x/\mi{cn}^*)))})^{q_e^*}\in \mi{GPow}_{{\mc L}\cup \tilde{\mbb{W}}^*}$;
by (\ref{eq8p}) for $\tilde{w}_{(\pi_1^{-1}(\forall x\, a),\pi_2^{-1}(a(x/\mi{cn}^*)))}$ and $q_e^*$, 
$a(x/\tilde{w}^\bullet)\gle a(x/\tilde{w}_{(\pi_1^{-1}(\forall x\, a),\pi_2^{-1}(a(x/\mi{cn}^*)))})^{q_e^*}\in \mbb{S}$,
$\tilde{w}^\bullet=\tilde{w}_{(\pi_1^{-1}(\forall x\, a),\pi_2^{-1}(a(x/\tilde{w}_{(\pi_1^{-1}(\forall x\, a),\pi_2^{-1}(a(x/\mi{cn}^*)))})^{q_e^*}))}\in \tilde{\mbb{W}}$;
$\tilde{w}^\bullet\in \mi{funcs}(a(x/\tilde{w}^\bullet)\gle a(x/\tilde{w}_{(\pi_1^{-1}(\forall x\, a),\pi_2^{-1}(a(x/\mi{cn}^*)))})^{q_e^*})\subseteq \mi{funcs}(\mbb{S})$,
$\tilde{w}^\bullet\in \tilde{\mbb{W}}^*\subseteq {\mc U}_{\mf M}$;
by (\ref{eq8n}) for $\forall x\, a$ and $\tilde{w}^\bullet$, $a(x/\tilde{w}^\bullet)\in \mi{atoms}(\mbb{S})\subseteq \delta[\xi]\subseteq \mi{dom}({\mc V})$;
${\mc V}(\forall x\, a)<{\mc V}(a(x/\tilde{w}^\bullet))\in (0,1]$,
$a(x/\tilde{w}^\bullet)\in \mi{GConj}_{{\mc A}^\gu}^{{\mc L}\cup \tilde{\mbb{W}}^*}$,
${\mc A}^\gu=\mi{atoms}(\mbb{S})\cup \{\gu\}\cup (\mi{tcons}(\mbb{S})\cap \overline{C}_{\mc L})\cup \mi{qatoms}(\mbb{S})\subseteq
             \mi{GAtom}_{{\mc L}\cup \tilde{\mbb{W}}^*}\cup \{\gu\}\cup \overline{C}_{\mc L}\cup \mi{GQAtom}_{{\mc L}\cup \tilde{\mbb{W}}^*}$,
$a(x/\tilde{w}^\bullet)\gle a(x/\tilde{w}_{(\pi_1^{-1}(\forall x\, a),\pi_2^{-1}(a(x/\mi{cn}^*)))})^{q_e^*}\in \mi{GOrdLit}_{{\mc A}^\gu}^{{\mc L}\cup \tilde{\mbb{W}}^*}\subseteq
                                                                                                               \mi{GOrdLit}_{\mi{GAtom}_{{\mc L}\cup \tilde{\mbb{W}}^*}\cup \{\gu\}\cup \overline{C}_{\mc L}\cup \mi{GQAtom}_{{\mc L}\cup \tilde{\mbb{W}}^*}}^{{\mc L}\cup \tilde{\mbb{W}}^*}$;
by (\ref{eq8az}) for $a(x/\tilde{w}^\bullet)$, either $a(x/\tilde{w}^\bullet)\geql \gz\in \mbb{S}$ or $\gz\gle a(x/\tilde{w}^\bullet)\in \mbb{S}$;
either $a(x/\tilde{w}^\bullet)\geql \gz\in \mbb{S}$,
$a(x/\tilde{w}^\bullet)\geql \gz\in \langle \mbb{S}\rangle$,
${\mc V}(a(x/\tilde{w}^\bullet))\overset{\text{(\ref{eq8ff}g)}}{=\!\!=} 0$, which is a contradiction with ${\mc V}(a(x/\tilde{w}^\bullet))\in (0,1]$;   
or $\gz\gle a(x/\tilde{w}^\bullet)\in \mbb{S}$;
$\gz\gle a(x/\tilde{w}^\bullet)\in \mbb{S}$,
$a(x/\mi{cn}^*)\neq a(x/\tilde{w}_{(\pi_1^{-1}(\forall x\, a),\pi_2^{-1}(a(x/\mi{cn}^*)))})$,
$a(x/\mi{cn}^*)\neq a(x/\tilde{w}_{(\pi_1^{-1}(\forall x\, a),\pi_2^{-1}(a(x/\mi{cn}^*)))})^{q_e^*}$,
$\pi_2^{-1}(a(x/\mi{cn}^*))\neq \pi_2^{-1}(a(x/\tilde{w}_{(\pi_1^{-1}(\forall x\, a),\pi_2^{-1}(a(x/\mi{cn}^*)))})^{q_e^*})$,
$\tilde{w}_{(\pi_1^{-1}(\forall x\, a),\pi_2^{-1}(a(x/\mi{cn}^*)))}\neq 
 \tilde{w}^\bullet=\tilde{w}_{(\pi_1^{-1}(\forall x\, a),\pi_2^{-1}(a(x/\tilde{w}_{(\pi_1^{-1}(\forall x\, a),\pi_2^{-1}(a(x/\mi{cn}^*)))})^{q_e^*}))}$,
$\mi{vars}(a)=\{x\}$,
$a(x/\tilde{w}_{(\pi_1^{-1}(\forall x\, a),\pi_2^{-1}(a(x/\mi{cn}^*)))})^{q_e^*}\neq a(x/\tilde{w}^\bullet)$,
$a(x/\tilde{w}_{(\pi_1^{-1}(\forall x\, a),\pi_2^{-1}(a(x/\mi{cn}^*)))})^{q_e^*}, a(x/\tilde{w}^\bullet)\not\in \{\gz,\gu\}$,
$a(x/\tilde{w}^\bullet)\not\sqsubseteq a(x/\tilde{w}_{(\pi_1^{-1}(\forall x\, a),\pi_2^{-1}(a(x/\mi{cn}^*)))})^{q_e^*}$;
$a(x/\tilde{w}^\bullet)\gle a(x/\tilde{w}_{(\pi_1^{-1}(\forall x\, a),\pi_2^{-1}(a(x/\mi{cn}^*)))})^{q_e^*}$ is not a contradiction or a tautology;
$\{a(x/\tilde{w}^\bullet)\gle a(x/\tilde{w}_{(\pi_1^{-1}(\forall x\, a),\pi_2^{-1}(a(x/\mi{cn}^*)))})^{q_e^*}\}\subseteq \mbb{S}$ is guarded with respect to $\mbb{S}$;
$a(x/\tilde{w}^\bullet)\gle\linebreak[4] a(x/\tilde{w}_{(\pi_1^{-1}(\forall x\, a),\pi_2^{-1}(a(x/\mi{cn}^*)))})^{q_e^*}\in \langle \mbb{S}\rangle$,
$a(x/\tilde{w}^\bullet)\gle a(x/\tilde{w}_{(\pi_1^{-1}(\forall x\, a),\pi_2^{-1}(a(x/\mi{cn}^*)))})^{q_e^*}=\mi{reduced}(a(x/\tilde{w}^\bullet)\gle\linebreak[4] a(x/\tilde{w}_{(\pi_1^{-1}(\forall x\, a),\pi_2^{-1}(a(x/\mi{cn}^*)))})^{q_e^*})\in \mi{clo}$,
\begin{alignat*}{1}
& {\mc V}(a(x/\tilde{w}^\bullet))\underset{\text{(\ref{eq8ff}f)}}{<} \\
& \|a(x/\tilde{w}_{(\pi_1^{-1}(\forall x\, a),\pi_2^{-1}(a(x/\mi{cn}^*)))})^{q_e^*}\|^{\mc V}={\mc V}(a(x/\tilde{w}_{(\pi_1^{-1}(\forall x\, a),\pi_2^{-1}(a(x/\mi{cn}^*)))}))^{q_e^*}< \\
& \bigfwedge_{u\in {\mc U}_{\mf M}} {\mc V}(a(x/u))={\mc V}(a(x/\tilde{w}_{(\pi_1^{-1}(\forall x\, a),\pi_2^{-1}(a(x/\mi{cn}^*)))}))^{w_e^*},
\end{alignat*}
which is a contradiction with $\bigfwedge_{u\in {\mc U}_{\mf M}} {\mc V}(a(x/u))\leq {\mc V}(a(x/\tilde{w}^\bullet))$.

Case 2.3:
$0<{\mc V}(\forall x\, a)<\bigfwedge_{u\in {\mc U}_{\mf M}} {\mc V}(a(x/u))\leq {\mc V}(a(x/\tilde{w}_{(\pi_1^{-1}(\forall x\, a),\pi_2^{-1}(a(x/\mi{cn}^*)))}))<1$.
Then $\forall x\, a\in \mi{qatoms}(\mbb{S})\subseteq \mi{dom}({\mc V})$;
for all $u\in {\mc U}_{\mf M}$, $a(x/u)\in \mi{dom}({\mc V})$;
$a(x/\tilde{w}_{(\pi_1^{-1}(\forall x\, a),\pi_2^{-1}(a(x/\mi{cn}^*)))})\in \mi{atoms}(\mbb{S})\subseteq \mi{dom}({\mc V})$,
${\mc V}(\forall x\, a), \bigfwedge_{u\in {\mc U}_{\mf M}} {\mc V}(a(x/u)), {\mc V}(a(x/\tilde{w}_{(\pi_1^{-1}(\forall x\, a),\pi_2^{-1}(a(x/\mi{cn}^*)))}))\in (0,1)$;
there exists $v_e^*\in \mbb{R}^+$ satisfying ${\mc V}(\forall x\, a)={\mc V}(a(x/\tilde{w}_{(\pi_1^{-1}(\forall x\, a),\pi_2^{-1}(a(x/\mi{cn}^*)))}))^{v_e^*}\in (0,1)$;
there exists $w_e^*\in \mbb{R}^+$ satisfying $\bigfwedge_{u\in {\mc U}_{\mf M}} {\mc V}(a(x/u))={\mc V}(a(x/\tilde{w}_{(\pi_1^{-1}(\forall x\, a),\pi_2^{-1}(a(x/\mi{cn}^*)))}))^{w_e^*}\in (0,1)$;
\begin{alignat*}{1}
& {\mc V}(\forall x\, a)={\mc V}(a(x/\tilde{w}_{(\pi_1^{-1}(\forall x\, a),\pi_2^{-1}(a(x/\mi{cn}^*)))}))^{v_e^*}< \\
& \bigfwedge_{u\in {\mc U}_{\mf M}} {\mc V}(a(x/u))={\mc V}(a(x/\tilde{w}_{(\pi_1^{-1}(\forall x\, a),\pi_2^{-1}(a(x/\mi{cn}^*)))}))^{w_e^*},
\end{alignat*}
$w_e^*<v_e^*$;
there exists $q_e^*\in \mbb{Q}^+$ satisfying $w_e^*<q_e^*<v_e^*$;
$a(x/\tilde{w}_{(\pi_1^{-1}(\forall x\, a),\pi_2^{-1}(a(x/\mi{cn}^*)))})^{q_e^*}\in \mi{GConj}_{{\mc A}^\gu}^{{\mc L}\cup \tilde{\mbb{W}}^*}=\mi{GConj}_{\mc A}^{{\mc L}\cup \tilde{\mbb{W}}^*}$,
$\mi{atoms}(a(x/\tilde{w}_{(\pi_1^{-1}(\forall x\, a),\pi_2^{-1}(a(x/\mi{cn}^*)))})^{q_e^*})\cup \mi{qatoms}(a(x/\tilde{w}_{(\pi_1^{-1}(\forall x\, a),\pi_2^{-1}(a(x/\mi{cn}^*)))})^{q_e^*})=\linebreak[4]
 \{a(x/\tilde{w}_{(\pi_1^{-1}(\forall x\, a),\pi_2^{-1}(a(x/\mi{cn}^*)))})\}\subseteq \mi{dom}({\mc V})$,
$\forall x\, a\neq a(x/\tilde{w}_{(\pi_1^{-1}(\forall x\, a),\pi_2^{-1}(a(x/\mi{cn}^*)))})$,
$(\mi{atoms}(\forall x\, a)\cup \mi{tcons}(\forall x\, a)\cup \mi{qatoms}(\forall x\, a))\cap 
 (\mi{atoms}(a(x/\tilde{w}_{(\pi_1^{-1}(\forall x\, a),\pi_2^{-1}(a(x/\mi{cn}^*)))})^{q_e^*})\cup 
  \mi{tcons}(a(x/\tilde{w}_{(\pi_1^{-1}(\forall x\, a),\pi_2^{-1}(a(x/\mi{cn}^*)))})^{q_e^*})\cup\linebreak[4]
  \mi{qatoms}(a(x/\tilde{w}_{(\pi_1^{-1}(\forall x\, a),\pi_2^{-1}(a(x/\mi{cn}^*)))})^{q_e^*}))=
 \{\forall x\, a\}\cap \{a(x/\tilde{w}_{(\pi_1^{-1}(\forall x\, a),\pi_2^{-1}(a(x/\mi{cn}^*)))})\}=\emptyset$,
$\forall x\, a\not\in \mi{GConj}_{\mi{tcons}(S)\cap \overline{C}_{\mc L}}^{\mc L}$;
by (\ref{eq8l}b) for $a(x/\tilde{w}_{(\pi_1^{-1}(\forall x\, a),\pi_2^{-1}(a(x/\mi{cn}^*)))})^{q_e^*}$ and $\forall x\, a$,
either $a(x/\tilde{w}_{(\pi_1^{-1}(\forall x\, a),\pi_2^{-1}(a(x/\mi{cn}^*)))})^{q_e^*}\gleq \forall x\, a\in \mbb{S}$ or $\forall x\, a\gle a(x/\tilde{w}_{(\pi_1^{-1}(\forall x\, a),\pi_2^{-1}(a(x/\mi{cn}^*)))})^{q_e^*}\in \mbb{S}$;
either $a(x/\tilde{w}_{(\pi_1^{-1}(\forall x\, a),\pi_2^{-1}(a(x/\mi{cn}^*)))})^{q_e^*}\gleq \forall x\, a\in \mbb{S}$,
${\mc A}^\gu=\mi{atoms}(\mbb{S})\cup \{\gu\}\cup (\mi{tcons}(\mbb{S})\cap \overline{C}_{\mc L})\cup \mi{qatoms}(\mbb{S})\subseteq
             \mi{GAtom}_{{\mc L}\cup \tilde{\mbb{W}}^*}\cup \{\gu\}\cup \overline{C}_{\mc L}\cup \mi{GQAtom}_{{\mc L}\cup \tilde{\mbb{W}}^*}$,
$a(x/\tilde{w}_{(\pi_1^{-1}(\forall x\, a),\pi_2^{-1}(a(x/\mi{cn}^*)))})^{q_e^*}\gleq \forall x\, a\in \mi{GOrdLit}_{{\mc A}^\gu}^{{\mc L}\cup \tilde{\mbb{W}}^*}\subseteq
                                                                                                       \mi{GOrdLit}_{\mi{GAtom}_{{\mc L}\cup \tilde{\mbb{W}}^*}\cup \{\gu\}\cup \overline{C}_{\mc L}\cup \mi{GQAtom}_{{\mc L}\cup \tilde{\mbb{W}}^*}}^{{\mc L}\cup \tilde{\mbb{W}}^*}$;
there does not exist a contradiction of $\mbb{S}$;
$\{a(x/\tilde{w}_{(\pi_1^{-1}(\forall x\, a),\pi_2^{-1}(a(x/\mi{cn}^*)))})^{q_e^*}\gleq \forall x\, a,\gz\gle a(x/\tilde{w}_{(\pi_1^{-1}(\forall x\, a),\pi_2^{-1}(a(x/\mi{cn}^*)))}),\forall x\, a\geql \gz\}\not\subseteq \mbb{S}$,\linebreak[4]
$\gz\gle a(x/\tilde{w}_{(\pi_1^{-1}(\forall x\, a),\pi_2^{-1}(a(x/\mi{cn}^*)))})\in \mbb{S}$,
either $\forall x\, a\geql \gz\in \mbb{S}$ or $\gz\gle \forall x\, a\in \mbb{S}$,
$\gz\gle \forall x\, a\in \mbb{S}$,
$\forall x\, a\neq a(x/\tilde{w}_{(\pi_1^{-1}(\forall x\, a),\pi_2^{-1}(a(x/\mi{cn}^*)))})^{q_e^*}$,
$\forall x\, a, a(x/\tilde{w}_{(\pi_1^{-1}(\forall x\, a),\pi_2^{-1}(a(x/\mi{cn}^*)))})^{q_e^*}\not\in \{\gz,\gu\}$,
$\forall x\, a\not\sqsubseteq a(x/\tilde{w}_{(\pi_1^{-1}(\forall x\, a),\pi_2^{-1}(a(x/\mi{cn}^*)))})^{q_e^*}$;
$a(x/\tilde{w}_{(\pi_1^{-1}(\forall x\, a),\pi_2^{-1}(a(x/\mi{cn}^*)))})^{q_e^*}\gleq \forall x\, a$ is not a contradiction or a tautology;
$\{a(x/\tilde{w}_{(\pi_1^{-1}(\forall x\, a),\pi_2^{-1}(a(x/\mi{cn}^*)))})^{q_e^*}\gleq \forall x\, a\}\subseteq \mbb{S}$ is guarded with respect to $\mbb{S}$;
$a(x/\tilde{w}_{(\pi_1^{-1}(\forall x\, a),\pi_2^{-1}(a(x/\mi{cn}^*)))})^{q_e^*}\gleq \forall x\, a\in \langle \mbb{S}\rangle$,
$a(x/\tilde{w}_{(\pi_1^{-1}(\forall x\, a),\pi_2^{-1}(a(x/\mi{cn}^*)))})^{q_e^*}\gleq \forall x\, a=\mi{reduced}(a(x/\tilde{w}_{(\pi_1^{-1}(\forall x\, a),\pi_2^{-1}(a(x/\mi{cn}^*)))})^{q_e^*}\gleq \forall x\, a)\in \mi{clo}$,
\begin{alignat*}{1}
& {\mc V}(a(x/\tilde{w}_{(\pi_1^{-1}(\forall x\, a),\pi_2^{-1}(a(x/\mi{cn}^*)))})^{q_e^*})={\mc V}(a(x/\tilde{w}_{(\pi_1^{-1}(\forall x\, a),\pi_2^{-1}(a(x/\mi{cn}^*)))}))^{q_e^*}\underset{\text{(\ref{eq8ff}e)}}{\leq} \\
& {\mc V}(\forall x\, a)={\mc V}(a(x/\tilde{w}_{(\pi_1^{-1}(\forall x\, a),\pi_2^{-1}(a(x/\mi{cn}^*)))}))^{v_e^*},
\end{alignat*}
$v_e^*\leq q_e^*$, which is a contradiction with $q_e^*<v_e^*$;
or $\forall x\, a\gle a(x/\tilde{w}_{(\pi_1^{-1}(\forall x\, a),\pi_2^{-1}(a(x/\mi{cn}^*)))})^{q_e^*}\in \mbb{S}$;
$\forall x\, a\gle a(x/\tilde{w}_{(\pi_1^{-1}(\forall x\, a),\pi_2^{-1}(a(x/\mi{cn}^*)))})^{q_e^*}\in \mbb{S}$,
$\tilde{w}_{(\pi_1^{-1}(\forall x\, a),\pi_2^{-1}(a(x/\mi{cn}^*)))}\in {\mc U}_{\mf M}$,
$a(x/\tilde{w}_{(\pi_1^{-1}(\forall x\, a),\pi_2^{-1}(a(x/\mi{cn}^*)))})\in \mi{atoms}(\mbb{S})\subseteq \mi{GAtom}_{{\mc L}\cup \tilde{\mbb{W}}^*}$,
$a(x/\tilde{w}_{(\pi_1^{-1}(\forall x\, a),\pi_2^{-1}(a(x/\mi{cn}^*)))})^{q_e^*}\in \mi{GPow}_{{\mc L}\cup \tilde{\mbb{W}}^*}$;
by (\ref{eq8p}) for $\tilde{w}_{(\pi_1^{-1}(\forall x\, a),\pi_2^{-1}(a(x/\mi{cn}^*)))}$ and $q_e^*$, 
$a(x/\tilde{w}^\bullet)\gle a(x/\tilde{w}_{(\pi_1^{-1}(\forall x\, a),\pi_2^{-1}(a(x/\mi{cn}^*)))})^{q_e^*}\in \mbb{S}$,
$\tilde{w}^\bullet=\tilde{w}_{(\pi_1^{-1}(\forall x\, a),\pi_2^{-1}(a(x/\tilde{w}_{(\pi_1^{-1}(\forall x\, a),\pi_2^{-1}(a(x/\mi{cn}^*)))})^{q_e^*}))}\in \tilde{\mbb{W}}$;
$\tilde{w}^\bullet\in \mi{funcs}(a(x/\tilde{w}^\bullet)\gle a(x/\tilde{w}_{(\pi_1^{-1}(\forall x\, a),\pi_2^{-1}(a(x/\mi{cn}^*)))})^{q_e^*})\subseteq \mi{funcs}(\mbb{S})$,
$\tilde{w}^\bullet\in \tilde{\mbb{W}}^*\subseteq {\mc U}_{\mf M}$;
by (\ref{eq8n}) for $\forall x\, a$ and $\tilde{w}^\bullet$, $a(x/\tilde{w}^\bullet)\in \mi{atoms}(\mbb{S})\subseteq \delta[\xi]\subseteq \mi{dom}({\mc V})$;
${\mc V}(\forall x\, a)<{\mc V}(a(x/\tilde{w}^\bullet))$,
$a(x/\tilde{w}^\bullet)\in \mi{GConj}_{{\mc A}^\gu}^{{\mc L}\cup \tilde{\mbb{W}}^*}$,
$a(x/\tilde{w}^\bullet)\gle a(x/\tilde{w}_{(\pi_1^{-1}(\forall x\, a),\pi_2^{-1}(a(x/\mi{cn}^*)))})^{q_e^*}\in \mi{GOrdLit}_{{\mc A}^\gu}^{{\mc L}\cup \tilde{\mbb{W}}^*}\subseteq
                                                                                                               \mi{GOrdLit}_{\mi{GAtom}_{{\mc L}\cup \tilde{\mbb{W}}^*}\cup \{\gu\}\cup \overline{C}_{\mc L}\cup \mi{GQAtom}_{{\mc L}\cup \tilde{\mbb{W}}^*}}^{{\mc L}\cup \tilde{\mbb{W}}^*}$;
by (\ref{eq8az}) for $a(x/\tilde{w}^\bullet)$, either $a(x/\tilde{w}^\bullet)\geql \gz\in \mbb{S}$ or $\gz\gle a(x/\tilde{w}^\bullet)\in \mbb{S}$;
either $a(x/\tilde{w}^\bullet)\geql \gz\in \mbb{S}$,
$a(x/\tilde{w}^\bullet)\geql \gz\in \langle \mbb{S}\rangle$,
${\mc V}(a(x/\tilde{w}^\bullet))\overset{\text{(\ref{eq8ff}g)}}{=\!\!=} 0$, which is a contradiction with $0<{\mc V}(\forall x\, a)<{\mc V}(a(x/\tilde{w}^\bullet))$;   
or $\gz\gle a(x/\tilde{w}^\bullet)\in \mbb{S}$;
$\gz\gle a(x/\tilde{w}^\bullet)\in \mbb{S}$,
$a(x/\mi{cn}^*)\neq a(x/\tilde{w}_{(\pi_1^{-1}(\forall x\, a),\pi_2^{-1}(a(x/\mi{cn}^*)))})$,
$a(x/\mi{cn}^*)\neq a(x/\tilde{w}_{(\pi_1^{-1}(\forall x\, a),\pi_2^{-1}(a(x/\mi{cn}^*)))})^{q_e^*}$,
$\pi_2^{-1}(a(x/\mi{cn}^*))\neq \pi_2^{-1}(a(x/\tilde{w}_{(\pi_1^{-1}(\forall x\, a),\pi_2^{-1}(a(x/\mi{cn}^*)))})^{q_e^*})$,
$\tilde{w}_{(\pi_1^{-1}(\forall x\, a),\pi_2^{-1}(a(x/\mi{cn}^*)))}\neq 
 \tilde{w}^\bullet=\tilde{w}_{(\pi_1^{-1}(\forall x\, a),\pi_2^{-1}(a(x/\tilde{w}_{(\pi_1^{-1}(\forall x\, a),\pi_2^{-1}(a(x/\mi{cn}^*)))})^{q_e^*}))}$,
$\mi{vars}(a)=\{x\}$,
$a(x/\tilde{w}_{(\pi_1^{-1}(\forall x\, a),\pi_2^{-1}(a(x/\mi{cn}^*)))})^{q_e^*}\neq a(x/\tilde{w}^\bullet)$,\linebreak[4]
$a(x/\tilde{w}_{(\pi_1^{-1}(\forall x\, a),\pi_2^{-1}(a(x/\mi{cn}^*)))})^{q_e^*}, a(x/\tilde{w}^\bullet)\not\in \{\gz,\gu\}$,
$a(x/\tilde{w}^\bullet)\not\sqsubseteq a(x/\tilde{w}_{(\pi_1^{-1}(\forall x\, a),\pi_2^{-1}(a(x/\mi{cn}^*)))})^{q_e^*}$;
$a(x/\tilde{w}^\bullet)\gle\linebreak[4] a(x/\tilde{w}_{(\pi_1^{-1}(\forall x\, a),\pi_2^{-1}(a(x/\mi{cn}^*)))})^{q_e^*}$ is not a contradiction or a tautology;
$\{a(x/\tilde{w}^\bullet)\gle a(x/\tilde{w}_{(\pi_1^{-1}(\forall x\, a),\pi_2^{-1}(a(x/\mi{cn}^*)))})^{q_e^*}\}\subseteq \mbb{S}$ is guarded with respect to $\mbb{S}$;
$a(x/\tilde{w}^\bullet)\gle a(x/\tilde{w}_{(\pi_1^{-1}(\forall x\, a),\pi_2^{-1}(a(x/\mi{cn}^*)))})^{q_e^*}\in \langle \mbb{S}\rangle$,
$a(x/\tilde{w}^\bullet)\gle\linebreak[4] a(x/\tilde{w}_{(\pi_1^{-1}(\forall x\, a),\pi_2^{-1}(a(x/\mi{cn}^*)))})^{q_e^*}=\mi{reduced}(a(x/\tilde{w}^\bullet)\gle a(x/\tilde{w}_{(\pi_1^{-1}(\forall x\, a),\pi_2^{-1}(a(x/\mi{cn}^*)))})^{q_e^*})\in \mi{clo}$,
\begin{alignat*}{1}
& {\mc V}(a(x/\tilde{w}^\bullet))\underset{\text{(\ref{eq8ff}f)}}{<} \\
& \|a(x/\tilde{w}_{(\pi_1^{-1}(\forall x\, a),\pi_2^{-1}(a(x/\mi{cn}^*)))})^{q_e^*}\|^{\mc V}={\mc V}(a(x/\tilde{w}_{(\pi_1^{-1}(\forall x\, a),\pi_2^{-1}(a(x/\mi{cn}^*)))}))^{q_e^*}< \\
& \bigfwedge_{u\in {\mc U}_{\mf M}} {\mc V}(a(x/u))={\mc V}(a(x/\tilde{w}_{(\pi_1^{-1}(\forall x\, a),\pi_2^{-1}(a(x/\mi{cn}^*)))}))^{w_e^*},
\end{alignat*}
which is a contradiction with $\bigfwedge_{u\in {\mc U}_{\mf M}} {\mc V}(a(x/u))\leq {\mc V}(a(x/\tilde{w}^\bullet))$.

So, in both Cases 1 and 2, (\ref{eq8q}) holds.
\qed
\end{proof}

\subsection{Full proof of the statement (\ref{eq8qq}) of Theorem \ref{T3}} 
\label{S7.25}

\begin{proof}
We get that $\exists x\, a\in \mi{qatoms}(\mbb{S})\subseteq \delta[\xi]=\mi{atoms}(\mbb{S})\cup \mi{qatoms}(\mbb{S})\subseteq \mi{dom}({\mc V})={\mc A}$;
for all $u\in {\mc U}_{\mf M}$, 
by (\ref{eq8n}) for $\exists x\, a$ and $u$, $a(x/u)\in \mi{atoms}(\mbb{S})\subseteq \delta[\xi]\subseteq \mi{dom}({\mc V})$;
by (\ref{eq8oo}) for $\exists x\, a$ and $u$, ${\mc V}(a(x/u))\leq {\mc V}(\exists x\, a)$;
$\bigfvee_{u\in {\mc U}_{\mf M}} {\mc V}(a(x/u))\leq {\mc V}(\exists x\, a)$.
We distinguish two cases for ${\mc V}(\exists x\, a)$.

Case 1:
There exists $u^*\in {\mc U}_{\mf M}$ such that ${\mc V}(\exists x\, a)={\mc V}(a(x/u^*))$.
Then $\exists x\, a\in \mi{dom}({\mc V})$;
for all $u\in {\mc U}_{\mf M}$, $a(x/u)\in \mi{dom}({\mc V})$;
$a(x/u^*)\in \mi{dom}({\mc V})$,
$\bigfvee_{u\in {\mc U}_{\mf M}} {\mc V}(a(x/u))\leq {\mc V}(\exists x\, a)$,
${\mc V}(\exists x\, a)={\mc V}(a(x/u^*))\leq \bigfvee_{u\in {\mc U}_{\mf M}} {\mc V}(a(x/u))$,
${\mc V}(\exists x\, a)=\bigfvee_{u\in {\mc U}_{\mf M}} {\mc V}(a(x/u))$.

Case 2:
For all $u\in {\mc U}_{\mf M}$, ${\mc V}(a(x/u))<{\mc V}(\exists x\, a)$.
Then $\exists x\, a\in \mi{qatoms}(\mbb{S})\subseteq \delta[\xi]\subseteq \mi{dom}({\mc V})$;
for all $u\in {\mc U}_{\mf M}$, $a(x/u)\in \mi{dom}({\mc V})$;
$\mi{cn}^*\in {\mc U}_{\mf M}$,
by (\ref{eq8n}) for $\exists x\, a$ and $\mi{cn}^*$, $a(x/\mi{cn}^*)\in \mi{atoms}(\mbb{S})\subseteq \delta[\xi]\subseteq \mi{dom}({\mc V})$;
${\mc V}(a(x/\mi{cn}^*))<{\mc V}(\exists x\, a)\in (0,1]$,
$\exists x\, a, a(x/\mi{cn}^*)\in \mi{GConj}_{{\mc A}^\gu}^{{\mc L}\cup \tilde{\mbb{W}}^*}=\mi{GConj}_{\mc A}^{{\mc L}\cup \tilde{\mbb{W}}^*}$,
$\exists x\, a\neq a(x/\mi{cn}^*)$,
$(\mi{atoms}(\exists x\, a)\cup \mi{tcons}(\exists x\, a)\cup \mi{qatoms}(\exists x\, a))\cap (\mi{atoms}(a(x/\mi{cn}^*))\cup \mi{tcons}(a(x/\mi{cn}^*))\cup \mi{qatoms}(a(x/\mi{cn}^*)))=
 \{\exists x\, a\}\cap \{a(x/\mi{cn}^*)\}=\emptyset$,
$\exists x\, a\not\in \mi{GConj}_{\mi{tcons}(S)\cap \overline{C}_{\mc L}}^{\mc L}$;
by (\ref{eq8l}b) for $\exists x\, a$ and $a(x/\mi{cn}^*)$, either $\exists x\, a\gleq a(x/\mi{cn}^*)\in \mbb{S}$ or $a(x/\mi{cn}^*)\gle \exists x\, a\in \mbb{S}$;
either $\exists x\, a\gleq a(x/\mi{cn}^*)$,
${\mc A}^\gu=\mi{atoms}(\mbb{S})\cup \{\gu\}\cup (\mi{tcons}(\mbb{S})\cap \overline{C}_{\mc L})\cup \mi{qatoms}(\mbb{S})\subseteq
             \mi{GAtom}_{{\mc L}\cup \tilde{\mbb{W}}^*}\cup \{\gu\}\cup \overline{C}_{\mc L}\cup \mi{GQAtom}_{{\mc L}\cup \tilde{\mbb{W}}^*}$,
$\exists x\, a\gleq a(x/\mi{cn}^*)\in \mi{GOrdLit}_{{\mc A}^\gu}^{{\mc L}\cup \tilde{\mbb{W}}^*}\subseteq
                                      \mi{GOrdLit}_{\mi{GAtom}_{{\mc L}\cup \tilde{\mbb{W}}^*}\cup \{\gu\}\cup \overline{C}_{\mc L}\cup \mi{GQAtom}_{{\mc L}\cup \tilde{\mbb{W}}^*}}^{{\mc L}\cup \tilde{\mbb{W}}^*}$;
by (\ref{eq8az}) for $\exists x\, a$, either $\exists x\, a\geql \gz\in \mbb{S}$ or $\gz\gle \exists x\, a\in \mbb{S}$;
by (\ref{eq8az}) for $a(x/\mi{cn}^*)$, either $a(x/\mi{cn}^*)\geql \gz\in \mbb{S}$ or $\gz\gle a(x/\mi{cn}^*)\in \mbb{S}$;
there does not exist a contradiction of $\mbb{S}$;
$\{\exists x\, a\gleq a(x/\mi{cn}^*),\gz\gle \exists x\, a,a(x/\mi{cn}^*)\geql \gz\}\not\subseteq \mbb{S}$;
either $\exists x\, a\geql \gz\in \mbb{S}$,
$\exists x\, a\geql \gz\in \langle \mbb{S}\rangle$,
${\mc V}(\exists x\, a)\overset{\text{(\ref{eq8ff}g)}}{=\!\!=} 0$, which is a contradiction with ${\mc V}(\exists x\, a)\in (0,1]$;
or $\gz\gle \exists x\, a\in \mbb{S}$,
$\gz\gle a(x/\mi{cn}^*)\in \mbb{S}$,
$\exists x\, a\neq a(x/\mi{cn}^*)$,
$\exists x\, a, a(x/\mi{cn}^*)\not\in \{\gz,\gu\}$,
$a(x/\mi{cn}^*)\not\sqsubseteq \exists x\, a$;
$\exists x\, a\gleq a(x/\mi{cn}^*)$ is not a contradiction or a tautology;
$\{\exists x\, a\gleq a(x/\mi{cn}^*)\}\subseteq \mbb{S}$ is guarded with respect to $\mbb{S}$;
$\exists x\, a\gleq a(x/\mi{cn}^*)\in \langle \mbb{S}\rangle$,
$\exists x\, a\gleq a(x/\mi{cn}^*)=\mi{reduced}(\exists x\, a\gleq a(x/\mi{cn}^*))\in \mi{clo}$,
${\mc V}(\exists x\, a)\underset{\text{(\ref{eq8ff}e)}}{\leq} {\mc V}(a(x/\mi{cn}^*))$, which is a contradiction with ${\mc V}(a(x/\mi{cn}^*))<{\mc V}(\exists x\, a)$;
or $a(x/\mi{cn}^*)\gle \exists x\, a\in \mbb{S}$;
$a(x/\mi{cn}^*)\gle \exists x\, a\in \mbb{S}$,
$\exists x\, a\in \mi{qatoms}(\mbb{S})\subseteq \mi{GQAtom}_{{\mc L}\cup \tilde{\mbb{W}}^*}$,
$a(x/\mi{cn}^*)\in \mi{atoms}(\mbb{S})\subseteq \mi{GAtom}_{{\mc L}\cup \tilde{\mbb{W}}^*}$,
$a(x/\mi{cn}^*)\in \mi{GPow}_{{\mc L}\cup \tilde{\mbb{W}}^*}$;
by (\ref{eq8pp}) for $\mi{cn}^*$ and $1$, $a(x/\mi{cn}^*)\gle a(x/\tilde{w}_{(\pi_1^{-1}(\exists x\, a),\pi_2^{-1}(a(x/\mi{cn}^*)))})\in \mbb{S}$;
$\tilde{w}_{(\pi_1^{-1}(\exists x\, a),\pi_2^{-1}(a(x/\mi{cn}^*)))}\in \tilde{\mbb{W}}$,
$\tilde{w}_{(\pi_1^{-1}(\exists x\, a),\pi_2^{-1}(a(x/\mi{cn}^*)))}\in \mi{funcs}(a(x/\mi{cn}^*)\gle a(x/\tilde{w}_{(\pi_1^{-1}(\exists x\, a),\pi_2^{-1}(a(x/\mi{cn}^*)))}))\subseteq \mi{funcs}(\mbb{S})$,
$\tilde{w}_{(\pi_1^{-1}(\exists x\, a),\pi_2^{-1}(a(x/\mi{cn}^*)))}\in \tilde{\mbb{W}}^*\subseteq {\mc U}_{\mf M}$;
by (\ref{eq8n}) for $\exists x\, a$ and $\tilde{w}_{(\pi_1^{-1}(\exists x\, a),\pi_2^{-1}(a(x/\mi{cn}^*)))}$, 
$a(x/\tilde{w}_{(\pi_1^{-1}(\exists x\, a),\pi_2^{-1}(a(x/\mi{cn}^*)))})\in \mi{atoms}(\mbb{S})\subseteq \delta[\xi]\subseteq \mi{dom}({\mc V})$;
${\mc V}(a(x/\tilde{w}_{(\pi_1^{-1}(\exists x\, a),\pi_2^{-1}(a(x/\mi{cn}^*)))}))<{\mc V}(\exists x\, a)$,
$a(x/\tilde{w}_{(\pi_1^{-1}(\exists x\, a),\pi_2^{-1}(a(x/\mi{cn}^*)))})\in \mi{GConj}_{{\mc A}^\gu}^{{\mc L}\cup \tilde{\mbb{W}}^*}=\mi{GConj}_{\mc A}^{{\mc L}\cup \tilde{\mbb{W}}^*}$,
$a(x/\mi{cn}^*)\gle a(x/\tilde{w}_{(\pi_1^{-1}(\exists x\, a),\pi_2^{-1}(a(x/\mi{cn}^*)))})\in \mi{GOrdLit}_{{\mc A}^\gu}^{{\mc L}\cup \tilde{\mbb{W}}^*}\subseteq
                                                                                               \mi{GOrdLit}_{\mi{GAtom}_{{\mc L}\cup \tilde{\mbb{W}}^*}\cup \{\gu\}\cup \overline{C}_{\mc L}\cup \mi{GQAtom}_{{\mc L}\cup \tilde{\mbb{W}}^*}}^{{\mc L}\cup \tilde{\mbb{W}}^*}$;
by (\ref{eq8az}) for $a(x/\tilde{w}_{(\pi_1^{-1}(\exists x\, a),\pi_2^{-1}(a(x/\mi{cn}^*)))})$, 
either $a(x/\tilde{w}_{(\pi_1^{-1}(\exists x\, a),\pi_2^{-1}(a(x/\mi{cn}^*)))})\geql \gz\in \mbb{S}$ or $\gz\gle a(x/\tilde{w}_{(\pi_1^{-1}(\exists x\, a),\pi_2^{-1}(a(x/\mi{cn}^*)))})\in \mbb{S}$;
$\{a(x/\mi{cn}^*)\gle a(x/\tilde{w}_{(\pi_1^{-1}(\exists x\, a),\pi_2^{-1}(a(x/\mi{cn}^*)))}),a(x/\tilde{w}_{(\pi_1^{-1}(\exists x\, a),\pi_2^{-1}(a(x/\mi{cn}^*)))})\geql \gz\}\not\subseteq \mbb{S}$,
$\gz\gle a(x/\tilde{w}_{(\pi_1^{-1}(\exists x\, a),\pi_2^{-1}(a(x/\mi{cn}^*)))})\in \mbb{S}$;
either $a(x/\mi{cn}^*)\geql \gz\in \mbb{S}$,
$a(x/\mi{cn}^*)\geql \gz\in \langle \mbb{S}\rangle$,
$\gz\gle a(x/\tilde{w}_{(\pi_1^{-1}(\exists x\, a),\pi_2^{-1}(a(x/\mi{cn}^*)))})\in \langle \mbb{S}\rangle$,
${\mc V}(a(x/\mi{cn}^*))\overset{\text{(\ref{eq8ff}g)}}{=\!\!=} 0\underset{\text{(\ref{eq8ff}h)}}{<} {\mc V}(a(x/\tilde{w}_{(\pi_1^{-1}(\exists x\, a),\pi_2^{-1}(a(x/\mi{cn}^*)))}))$; 
or $\gz\gle a(x/\mi{cn}^*)\in \mbb{S}$,
$\mi{cn}^*\in \mi{Func}_{\mc L}$,
$\{\mi{cn}^*\}\cap \{\tilde{w}_{(\pi_1^{-1}(\exists x\, a),\pi_2^{-1}(a(x/\mi{cn}^*)))}\}=\mi{Func}_{\mc L}\cap \tilde{\mbb{W}}=\emptyset$,
$\mi{cn}^*\neq \tilde{w}_{(\pi_1^{-1}(\exists x\, a),\pi_2^{-1}(a(x/\mi{cn}^*)))}$,
$\mi{vars}(a)=\{x\}$,
$a(x/\mi{cn}^*)\neq a(x/\tilde{w}_{(\pi_1^{-1}(\exists x\, a),\pi_2^{-1}(a(x/\mi{cn}^*)))})$,
$a(x/\mi{cn}^*), a(x/\tilde{w}_{(\pi_1^{-1}(\exists x\, a),\pi_2^{-1}(a(x/\mi{cn}^*)))})\not\in \{\gz,\gu\}$,
$a(x/\mi{cn}^*)\not\sqsubseteq a(x/\tilde{w}_{(\pi_1^{-1}(\exists x\, a),\pi_2^{-1}(a(x/\mi{cn}^*)))})$;
$a(x/\mi{cn}^*)\gle\linebreak[4] a(x/\tilde{w}_{(\pi_1^{-1}(\exists x\, a),\pi_2^{-1}(a(x/\mi{cn}^*)))})$ is not a contradiction or a tautology;
$\{a(x/\mi{cn}^*)\gle a(x/\tilde{w}_{(\pi_1^{-1}(\exists x\, a),\pi_2^{-1}(a(x/\mi{cn}^*)))})\}\subseteq \mbb{S}$ is guarded with respect to $\mbb{S}$;
$a(x/\mi{cn}^*)\gle a(x/\tilde{w}_{(\pi_1^{-1}(\exists x\, a),\pi_2^{-1}(a(x/\mi{cn}^*)))})\in \langle \mbb{S}\rangle$,
$a(x/\mi{cn}^*)\gle a(x/\tilde{w}_{(\pi_1^{-1}(\exists x\, a),\pi_2^{-1}(a(x/\mi{cn}^*)))})=\mi{reduced}(a(x/\mi{cn}^*)\gle a(x/\tilde{w}_{(\pi_1^{-1}(\exists x\, a),\pi_2^{-1}(a(x/\mi{cn}^*)))}))\in \mi{clo}$,
${\mc V}(a(x/\mi{cn}^*))\underset{\text{(\ref{eq8ff}f)}}{<} {\mc V}(a(x/\tilde{w}_{(\pi_1^{-1}(\exists x\, a),\pi_2^{-1}(a(x/\mi{cn}^*)))}))$;
\begin{equation*}
{\mc V}(a(x/\mi{cn}^*))<{\mc V}(a(x/\tilde{w}_{(\pi_1^{-1}(\exists x\, a),\pi_2^{-1}(a(x/\mi{cn}^*)))}))\leq \bigfvee_{u\in {\mc U}_{\mf M}} {\mc V}(a(x/u))\leq {\mc V}(\exists x\, a),
\end{equation*}
${\mc V}(\exists x\, a), \bigfvee_{u\in {\mc U}_{\mf M}} {\mc V}(a(x/u))\in (0,1]$,
${\mc V}(a(x/\tilde{w}_{(\pi_1^{-1}(\exists x\, a),\pi_2^{-1}(a(x/\mi{cn}^*)))}))\in (0,1)$.
We get two cases for ${\mc V}(\exists x\, a)$ and $\bigfvee_{u\in {\mc U}_{\mf M}} {\mc V}(a(x/u))$.

Case 2.1:
${\mc V}(\exists x\, a)=\bigfvee_{u\in {\mc U}_{\mf M}} {\mc V}(a(x/u))$.

Case 2.2:
$0<{\mc V}(a(x/\tilde{w}_{(\pi_1^{-1}(\exists x\, a),\pi_2^{-1}(a(x/\mi{cn}^*)))}))\leq \bigfvee_{u\in {\mc U}_{\mf M}} {\mc V}(a(x/u))<{\mc V}(\exists x\, a)$.
Then $\exists x\, a\in \mi{qatoms}(\mbb{S})\subseteq \delta[\xi]\subseteq \mi{dom}({\mc V})$;
for all $u\in {\mc U}_{\mf M}$, $a(x/u)\in \mi{dom}({\mc V})$;
$a(x/\tilde{w}_{(\pi_1^{-1}(\exists x\, a),\pi_2^{-1}(a(x/\mi{cn}^*)))})\in \mi{atoms}(\mbb{S})\subseteq \mi{dom}({\mc V})$,
${\mc V}(\exists x\, a)\in (0,1]$,
$\bigfvee_{u\in {\mc U}_{\mf M}} {\mc V}(a(x/u)), {\mc V}(a(x/\tilde{w}_{(\pi_1^{-1}(\exists x\, a),\pi_2^{-1}(a(x/\mi{cn}^*)))}))\in (0,1)$;
there exists $v_e^*\in \mbb{R}_0^+$ satisfying ${\mc V}(\exists x\, a)={\mc V}(a(x/\tilde{w}_{(\pi_1^{-1}(\exists x\, a),\pi_2^{-1}(a(x/\mi{cn}^*)))}))^{v_e^*}\in (0,1]$;
there exists $w_e^*\in \mbb{R}^+$ satisfying $\bigfvee_{u\in {\mc U}_{\mf M}} {\mc V}(a(x/u))={\mc V}(a(x/\tilde{w}_{(\pi_1^{-1}(\exists x\, a),\pi_2^{-1}(a(x/\mi{cn}^*)))}))^{w_e^*}\in (0,1)$;
\begin{alignat*}{1}
& \bigfvee_{u\in {\mc U}_{\mf M}} {\mc V}(a(x/u))={\mc V}(a(x/\tilde{w}_{(\pi_1^{-1}(\exists x\, a),\pi_2^{-1}(a(x/\mi{cn}^*)))}))^{w_e^*}< \\
& {\mc V}(\exists x\, a)={\mc V}(a(x/\tilde{w}_{(\pi_1^{-1}(\exists x\, a),\pi_2^{-1}(a(x/\mi{cn}^*)))}))^{v_e^*},
\end{alignat*}
$v_e^*<w_e^*$;
there exists $q_e^*\in \mbb{Q}^+$ satisfying $v_e^*<q_e^*<w_e^*$;
$a(x/\tilde{w}_{(\pi_1^{-1}(\exists x\, a),\pi_2^{-1}(a(x/\mi{cn}^*)))})^{q_e^*}\in \mi{GConj}_{{\mc A}^\gu}^{{\mc L}\cup \tilde{\mbb{W}}^*}=\mi{GConj}_{\mc A}^{{\mc L}\cup \tilde{\mbb{W}}^*}$,
$\mi{atoms}(a(x/\tilde{w}_{(\pi_1^{-1}(\exists x\, a),\pi_2^{-1}(a(x/\mi{cn}^*)))})^{q_e^*})\cup \mi{qatoms}(a(x/\tilde{w}_{(\pi_1^{-1}(\exists x\, a),\pi_2^{-1}(a(x/\mi{cn}^*)))})^{q_e^*})=\linebreak[4]
 \{a(x/\tilde{w}_{(\pi_1^{-1}(\exists x\, a),\pi_2^{-1}(a(x/\mi{cn}^*)))})\}\subseteq \mi{dom}({\mc V})$,
$\exists x\, a\neq a(x/\tilde{w}_{(\pi_1^{-1}(\exists x\, a),\pi_2^{-1}(a(x/\mi{cn}^*)))})$,
$(\mi{atoms}(\exists x\, a)\cup \mi{tcons}(\exists x\, a)\cup \mi{qatoms}(\exists x\, a))\cap 
 (\mi{atoms}(a(x/\tilde{w}_{(\pi_1^{-1}(\exists x\, a),\pi_2^{-1}(a(x/\mi{cn}^*)))})^{q_e^*})\cup 
  \mi{tcons}(a(x/\tilde{w}_{(\pi_1^{-1}(\exists x\, a),\pi_2^{-1}(a(x/\mi{cn}^*)))})^{q_e^*})\cup\linebreak[4]
  \mi{qatoms}(a(x/\tilde{w}_{(\pi_1^{-1}(\exists x\, a),\pi_2^{-1}(a(x/\mi{cn}^*)))})^{q_e^*}))=
 \{\exists x\, a\}\cap \{a(x/\tilde{w}_{(\pi_1^{-1}(\exists x\, a),\pi_2^{-1}(a(x/\mi{cn}^*)))})\}=\emptyset$,
$\exists x\, a\not\in \mi{GConj}_{\mi{tcons}(S)\cap \overline{C}_{\mc L}}^{\mc L}$;
by (\ref{eq8l}b) for $\exists x\, a$ and $a(x/\tilde{w}_{(\pi_1^{-1}(\exists x\, a),\pi_2^{-1}(a(x/\mi{cn}^*)))})^{q_e^*}$,
either $\exists x\, a\gleq a(x/\tilde{w}_{(\pi_1^{-1}(\exists x\, a),\pi_2^{-1}(a(x/\mi{cn}^*)))})^{q_e^*}\in \mbb{S}$ or $a(x/\tilde{w}_{(\pi_1^{-1}(\exists x\, a),\pi_2^{-1}(a(x/\mi{cn}^*)))})^{q_e^*}\gle \exists x\, a\in \mbb{S}$;
either $\exists x\, a\gleq a(x/\tilde{w}_{(\pi_1^{-1}(\exists x\, a),\pi_2^{-1}(a(x/\mi{cn}^*)))})^{q_e^*}\in \mbb{S}$,
${\mc A}^\gu=\mi{atoms}(\mbb{S})\cup \{\gu\}\cup (\mi{tcons}(\mbb{S})\cap \overline{C}_{\mc L})\cup \mi{qatoms}(\mbb{S})\subseteq
             \mi{GAtom}_{{\mc L}\cup \tilde{\mbb{W}}^*}\cup \{\gu\}\cup \overline{C}_{\mc L}\cup \mi{GQAtom}_{{\mc L}\cup \tilde{\mbb{W}}^*}$,
$\exists x\, a\gleq a(x/\tilde{w}_{(\pi_1^{-1}(\exists x\, a),\pi_2^{-1}(a(x/\mi{cn}^*)))})^{q_e^*}\in \mi{GOrdLit}_{{\mc A}^\gu}^{{\mc L}\cup \tilde{\mbb{W}}^*}\subseteq
                                                                                                       \mi{GOrdLit}_{\mi{GAtom}_{{\mc L}\cup \tilde{\mbb{W}}^*}\cup \{\gu\}\cup \overline{C}_{\mc L}\cup \mi{GQAtom}_{{\mc L}\cup \tilde{\mbb{W}}^*}}^{{\mc L}\cup \tilde{\mbb{W}}^*}$,
either $\exists x\, a\geql \gz\in \mbb{S}$ or $\gz\gle \exists x\, a\in \mbb{S}$;
either $\exists x\, a\geql \gz\in \mbb{S}$,
$\exists x\, a\geql \gz\in \langle \mbb{S}\rangle$,
${\mc V}(\exists x\, a)\overset{\text{(\ref{eq8ff}g)}}{=\!\!=} 0$, which is a contradiction with ${\mc V}(\exists x\, a)\in (0,1]$;
or $\gz\gle \exists x\, a\in \mbb{S}$,
$\gz\gle a(x/\tilde{w}_{(\pi_1^{-1}(\exists x\, a),\pi_2^{-1}(a(x/\mi{cn}^*)))})\in \mbb{S}$,
$\exists x\, a\neq a(x/\tilde{w}_{(\pi_1^{-1}(\exists x\, a),\pi_2^{-1}(a(x/\mi{cn}^*)))})^{q_e^*}$,
$\exists x\, a, a(x/\tilde{w}_{(\pi_1^{-1}(\exists x\, a),\pi_2^{-1}(a(x/\mi{cn}^*)))})^{q_e^*}\not\in \{\gz,\gu\}$,
$a(x/\tilde{w}_{(\pi_1^{-1}(\exists x\, a),\pi_2^{-1}(a(x/\mi{cn}^*)))})^{q_e^*}\not\sqsubseteq \exists x\, a$;
$\exists x\, a\gleq a(x/\tilde{w}_{(\pi_1^{-1}(\exists x\, a),\pi_2^{-1}(a(x/\mi{cn}^*)))})^{q_e^*}$ is not a contradiction or a tautology;
$\{\exists x\, a\gleq a(x/\tilde{w}_{(\pi_1^{-1}(\exists x\, a),\pi_2^{-1}(a(x/\mi{cn}^*)))})^{q_e^*}\}\subseteq \mbb{S}$ is guarded with respect to $\mbb{S}$;\linebreak[4]
$\exists x\, a\gleq a(x/\tilde{w}_{(\pi_1^{-1}(\exists x\, a),\pi_2^{-1}(a(x/\mi{cn}^*)))})^{q_e^*}\in \langle \mbb{S}\rangle$,
$\exists x\, a\gleq a(x/\tilde{w}_{(\pi_1^{-1}(\exists x\, a),\pi_2^{-1}(a(x/\mi{cn}^*)))})^{q_e^*}=\mi{reduced}(\exists x\, a\gleq a(x/\tilde{w}_{(\pi_1^{-1}(\exists x\, a),\pi_2^{-1}(a(x/\mi{cn}^*)))})^{q_e^*})\in \mi{clo}$,
\begin{alignat*}{1}
& {\mc V}(\exists x\, a)={\mc V}(a(x/\tilde{w}_{(\pi_1^{-1}(\exists x\, a),\pi_2^{-1}(a(x/\mi{cn}^*)))}))^{v_e^*}\underset{\text{(\ref{eq8ff}e)}}{\leq} \\
& {\mc V}(a(x/\tilde{w}_{(\pi_1^{-1}(\exists x\, a),\pi_2^{-1}(a(x/\mi{cn}^*)))})^{q_e^*})={\mc V}(a(x/\tilde{w}_{(\pi_1^{-1}(\exists x\, a),\pi_2^{-1}(a(x/\mi{cn}^*)))}))^{q_e^*},
\end{alignat*}
$q_e^*\leq v_e^*$, which is a contradiction with $v_e^*<q_e^*$;
or $a(x/\tilde{w}_{(\pi_1^{-1}(\exists x\, a),\pi_2^{-1}(a(x/\mi{cn}^*)))})^{q_e^*}\gle \exists x\, a\in \mbb{S}$;\linebreak[4]
$a(x/\tilde{w}_{(\pi_1^{-1}(\exists x\, a),\pi_2^{-1}(a(x/\mi{cn}^*)))})^{q_e^*}\gle \exists x\, a\in \mbb{S}$,
$\tilde{w}_{(\pi_1^{-1}(\exists x\, a),\pi_2^{-1}(a(x/\mi{cn}^*)))}\in {\mc U}_{\mf M}$,
$a(x/\tilde{w}_{(\pi_1^{-1}(\exists x\, a),\pi_2^{-1}(a(x/\mi{cn}^*)))})\in \mi{atoms}(\mbb{S})\subseteq \mi{GAtom}_{{\mc L}\cup \tilde{\mbb{W}}^*}$,
$a(x/\tilde{w}_{(\pi_1^{-1}(\exists x\, a),\pi_2^{-1}(a(x/\mi{cn}^*)))})^{q_e^*}\in \mi{GPow}_{{\mc L}\cup \tilde{\mbb{W}}^*}$;
by (\ref{eq8pp}) for $\tilde{w}_{(\pi_1^{-1}(\exists x\, a),\pi_2^{-1}(a(x/\mi{cn}^*)))}$ and $q_e^*$, 
$a(x/\tilde{w}_{(\pi_1^{-1}(\exists x\, a),\pi_2^{-1}(a(x/\mi{cn}^*)))})^{q_e^*}\gle a(x/\tilde{w}^\bullet)\in \mbb{S}$,
$\tilde{w}^\bullet=\tilde{w}_{(\pi_1^{-1}(\exists x\, a),\pi_2^{-1}(a(x/\tilde{w}_{(\pi_1^{-1}(\exists x\, a),\pi_2^{-1}(a(x/\mi{cn}^*)))})^{q_e^*}))}\in \tilde{\mbb{W}}$;
$\tilde{w}^\bullet\in \mi{funcs}(a(x/\tilde{w}_{(\pi_1^{-1}(\exists x\, a),\pi_2^{-1}(a(x/\mi{cn}^*)))})^{q_e^*}\gle a(x/\tilde{w}^\bullet))\subseteq \mi{funcs}(\mbb{S})$,
$\tilde{w}^\bullet\in \tilde{\mbb{W}}^*\subseteq {\mc U}_{\mf M}$;
by (\ref{eq8n}) for $\exists x\, a$ and $\tilde{w}^\bullet$, $a(x/\tilde{w}^\bullet)\in \mi{atoms}(\mbb{S})\subseteq \delta[\xi]\subseteq \mi{dom}({\mc V})$;
${\mc V}(a(x/\tilde{w}^\bullet))<{\mc V}(\exists x\, a)$,
$a(x/\tilde{w}^\bullet)\in \mi{GConj}_{{\mc A}^\gu}^{{\mc L}\cup \tilde{\mbb{W}}^*}=\mi{GConj}_{\mc A}^{{\mc L}\cup \tilde{\mbb{W}}^*}$,
$a(x/\tilde{w}_{(\pi_1^{-1}(\exists x\, a),\pi_2^{-1}(a(x/\mi{cn}^*)))})^{q_e^*}\gle a(x/\tilde{w}^\bullet)\in \mi{GOrdLit}_{{\mc A}^\gu}^{{\mc L}\cup \tilde{\mbb{W}}^*}\subseteq
                                                                                                               \mi{GOrdLit}_{\mi{GAtom}_{{\mc L}\cup \tilde{\mbb{W}}^*}\cup \{\gu\}\cup \overline{C}_{\mc L}\cup \mi{GQAtom}_{{\mc L}\cup \tilde{\mbb{W}}^*}}^{{\mc L}\cup \tilde{\mbb{W}}^*}$;
there does not exist a contradiction of $\mbb{S}$;
$\{a(x/\tilde{w}_{(\pi_1^{-1}(\exists x\, a),\pi_2^{-1}(a(x/\mi{cn}^*)))})^{q_e^*}\gle a(x/\tilde{w}^\bullet),a(x/\tilde{w}^\bullet)\geql \gz\}\not\subseteq \mbb{S}$;
by (\ref{eq8az}) for $a(x/\tilde{w}^\bullet)$, either $a(x/\tilde{w}^\bullet)\geql \gz\in \mbb{S}$ or $\gz\gle a(x/\tilde{w}^\bullet)\in \mbb{S}$;
$\gz\gle a(x/\tilde{w}^\bullet)\in \mbb{S}$,
$a(x/\mi{cn}^*)\neq a(x/\tilde{w}_{(\pi_1^{-1}(\exists x\, a),\pi_2^{-1}(a(x/\mi{cn}^*)))})$,
$a(x/\mi{cn}^*)\neq a(x/\tilde{w}_{(\pi_1^{-1}(\exists x\, a),\pi_2^{-1}(a(x/\mi{cn}^*)))})^{q_e^*}$,
$\pi_2^{-1}(a(x/\mi{cn}^*))\neq \pi_2^{-1}(a(x/\tilde{w}_{(\pi_1^{-1}(\exists x\, a),\pi_2^{-1}(a(x/\mi{cn}^*)))})^{q_e^*})$,
$\tilde{w}_{(\pi_1^{-1}(\exists x\, a),\pi_2^{-1}(a(x/\mi{cn}^*)))}\neq 
 \tilde{w}^\bullet=\tilde{w}_{(\pi_1^{-1}(\exists x\, a),\pi_2^{-1}(a(x/\tilde{w}_{(\pi_1^{-1}(\exists x\, a),\pi_2^{-1}(a(x/\mi{cn}^*)))})^{q_e^*}))}$,
$\mi{vars}(a)=\{x\}$,
$a(x/\tilde{w}_{(\pi_1^{-1}(\exists x\, a),\pi_2^{-1}(a(x/\mi{cn}^*)))})^{q_e^*}\neq a(x/\tilde{w}^\bullet)$,\linebreak[4]
$a(x/\tilde{w}_{(\pi_1^{-1}(\exists x\, a),\pi_2^{-1}(a(x/\mi{cn}^*)))})^{q_e^*}, a(x/\tilde{w}^\bullet)\not\in \{\gz,\gu\}$,
$a(x/\tilde{w}_{(\pi_1^{-1}(\exists x\, a),\pi_2^{-1}(a(x/\mi{cn}^*)))})^{q_e^*}\not\sqsubseteq a(x/\tilde{w}^\bullet)$;\linebreak[4]
$a(x/\tilde{w}_{(\pi_1^{-1}(\exists x\, a),\pi_2^{-1}(a(x/\mi{cn}^*)))})^{q_e^*}\gle a(x/\tilde{w}^\bullet)$ is not a contradiction or a tautology;
$\{a(x/\tilde{w}_{(\pi_1^{-1}(\exists x\, a),\pi_2^{-1}(a(x/\mi{cn}^*)))})^{q_e^*}\gle a(x/\tilde{w}^\bullet)\}\subseteq \mbb{S}$ is guarded with respect to $\mbb{S}$;
$a(x/\tilde{w}_{(\pi_1^{-1}(\exists x\, a),\pi_2^{-1}(a(x/\mi{cn}^*)))})^{q_e^*}\gle a(x/\tilde{w}^\bullet)\in \langle \mbb{S}\rangle$,\linebreak[4]
$a(x/\tilde{w}_{(\pi_1^{-1}(\exists x\, a),\pi_2^{-1}(a(x/\mi{cn}^*)))})^{q_e^*}\gle a(x/\tilde{w}^\bullet)=\mi{reduced}(a(x/\tilde{w}_{(\pi_1^{-1}(\exists x\, a),\pi_2^{-1}(a(x/\mi{cn}^*)))})^{q_e^*}\gle a(x/\tilde{w}^\bullet))\in \mi{clo}$,
\begin{alignat*}{1}
& \bigfvee_{u\in {\mc U}_{\mf M}} {\mc V}(a(x/u))={\mc V}(a(x/\tilde{w}_{(\pi_1^{-1}(\exists x\, a),\pi_2^{-1}(a(x/\mi{cn}^*)))}))^{w_e^*}< \\
& \|a(x/\tilde{w}_{(\pi_1^{-1}(\exists x\, a),\pi_2^{-1}(a(x/\mi{cn}^*)))})^{q_e^*}\|^{\mc V}={\mc V}(a(x/\tilde{w}_{(\pi_1^{-1}(\exists x\, a),\pi_2^{-1}(a(x/\mi{cn}^*)))}))^{q_e^*}\underset{\text{(\ref{eq8ff}f)}}{<} \\
& {\mc V}(a(x/\tilde{w}^\bullet)),
\end{alignat*}
which is a contradiction with ${\mc V}(a(x/\tilde{w}^\bullet))\leq \bigfvee_{u\in {\mc U}_{\mf M}} {\mc V}(a(x/u))$.

So, in both Cases 1 and 2, (\ref{eq8qq}) holds.
\qed
\end{proof}

\subsection{Full proof of the statement (\ref{eq8r}) of Theorem \ref{T3}} 
\label{S7.26}

\begin{proof}
Let $t\in \mi{Term}_{{\mc L}\cup \tilde{\mbb{W}}^*}$ and $e\in {\mc S}_{\mf M}$.
We prove $\|t\|_e^{\mf M}=t(e|_{\mi{vars}(t)})$.
We proceed by induction on $t$.

Case 1 (the base case):
$t\in \mi{Var}_{\mc L}$.
Then $\mi{vars}(t)=\{t\}\subseteq \mi{Var}_{\mc L}$,
$e\in {\mc S}_{\mf M}$, 
$e : \mi{Var}_{\mc L}\longrightarrow {\mc U}_{\mf M}=\mi{GTerm}_{{\mc L}\cup \tilde{\mbb{W}}^*}$,
$e|_{\mi{vars}(t)} : \mi{vars}(t)\longrightarrow \mi{GTerm}_{{\mc L}\cup \tilde{\mbb{W}}^*}$,
$e|_{\mi{vars}(t)}\in \mi{Subst}_{{\mc L}\cup \tilde{\mbb{W}}^*}$,
$\mi{dom}(e|_{\mi{vars}(t)})=\mi{vars}(t)$;
$e|_{\mi{vars}(t)}$ is applicable to $t$;
$\|t\|_e^{\mf M}=t(e|_{\mi{vars}(t)})=e|_{\mi{vars}(t)}(t)=e(t)$.

Case 2 (the induction case):
$t=f(t_1,\dots,t_n)\in \mi{Term}_{{\mc L}\cup \tilde{\mbb{W}}^*}$, $f\in \mi{Func}_{{\mc L}\cup \tilde{\mbb{W}}^*}$, $t_i\in \mi{Term}_{{\mc L}\cup \tilde{\mbb{W}}^*}$.
Then $\mi{vars}(t)\subseteq_{\mc F} \mi{Var}_{\mc L}$,
$e\in {\mc S}_{\mf M}$, 
$e : \mi{Var}_{\mc L}\longrightarrow {\mc U}_{\mf M}=\mi{GTerm}_{{\mc L}\cup \tilde{\mbb{W}}^*}$,
$e|_{\mi{vars}(t)} : \mi{vars}(t)\longrightarrow \mi{GTerm}_{{\mc L}\cup \tilde{\mbb{W}}^*}$,
$e|_{\mi{vars}(t)}\in \mi{Subst}_{{\mc L}\cup \tilde{\mbb{W}}^*}$,
$\mi{dom}(e|_{\mi{vars}(t)})=\mi{vars}(t)$;
$e|_{\mi{vars}(t)}$ is applicable to $t$;
for all $1\leq i\leq n$, 
$\mi{vars}(t_i)\subseteq_{\mc F} \mi{Var}_{\mc L}$,
$e|_{\mi{vars}(t_i)} : \mi{vars}(t_i)\longrightarrow \mi{GTerm}_{{\mc L}\cup \tilde{\mbb{W}}^*}$,
$e|_{\mi{vars}(t_i)}\in \mi{Subst}_{{\mc L}\cup \tilde{\mbb{W}}^*}$,
$\mi{dom}(e|_{\mi{vars}(t)})=\mi{vars}(t)\supseteq \mi{dom}(e|_{\mi{vars}(t_i)})=\mi{vars}(t_i)$,
$e|_{\mi{vars}(t_i)}\subseteq e|_{\mi{vars}(t)}$;
$e|_{\mi{vars}(t_i)}$ and $e|_{\mi{vars}(t)}$ are applicable to $t_i$;
by induction hypothesis for all $1\leq i\leq n$, $\|t_i\|_e^{\mf M}=t_i(e|_{\mi{vars}(t_i)})\in {\mc U}_{\mf M}$;
$\|t\|_e^{\mf M}=\|f(t_1,\dots,t_n)\|_e^{\mf M}=f^{\mf M}(\|t_1\|_e^{\mf M},\dots,\|t_n\|_e^{\mf M})=f(\|t_1\|_e^{\mf M},\dots,\|t_n\|_e^{\mf M})=
 t(e|_{\mi{vars}(t)})=f(t_1,\dots,t_n)e|_{\mi{vars}(t)}=f(t_1(e|_{\mi{vars}(t)}),\dots,t_n(e|_{\mi{vars}(t)}))=f(t_1(e|_{\mi{vars}(t_1)}),\dots,t_n(e|_{\mi{vars}(t_n)}))$.

The induction is completed.
Hence, for all $t\in \mi{Term}_{{\mc L}\cup \tilde{\mbb{W}}^*}$ and $e\in {\mc S}_{\mf M}$, 
$\|t\|_e^{\mf M}=t(e|_{\mi{vars}(t)})\in {\mc U}_{\mf M}=\mi{GTerm}_{{\mc L}\cup \tilde{\mbb{W}}^*}\subseteq \mi{Term}_{{\mc L}\cup \tilde{\mbb{W}}^*}$;
$\|t(e|_{\mi{vars}(t)})\|_e^{\mf M}=(t(e|_{\mi{vars}(t)}))e|_{\mi{vars}(t)}=t(e|_{\mi{vars}(t)})$;
for all $t\in \mi{Term}_{{\mc L}\cup \tilde{\mbb{W}}^*}$ and $e\in {\mc S}_{\mf M}$, $\|t\|_e^{\mf M}=\|t(e|_{\mi{vars}(t)})\|_e^{\mf M}=t(e|_{\mi{vars}(t)})$;
(a) holds.

Let $a\in \mi{Atom}_{{\mc L}\cup \tilde{\mbb{W}}^*}\cup \{\gz,\gu\}\cup \overline{C}_{\mc L}\cup \mi{QAtom}_{{\mc L}\cup \tilde{\mbb{W}}^*}$ and $e\in {\mc S}_{\mf M}$.
We get three cases for $a$.

Case 1:
$a=p(t_1,\dots,t_n)\in \mi{Atom}_{{\mc L}\cup \tilde{\mbb{W}}^*}$, $p\in \mi{Pred}_{{\mc L}\cup \tilde{\mbb{W}}^*}=\mi{Pred}_{\mc L}$, $t_i\in \mi{Term}_{{\mc L}\cup \tilde{\mbb{W}}^*}$, and 
$e\in {\mc S}_{\mf M}$.
Then $\mi{freevars}(a)=\mi{vars}(a)\subseteq_{\mc F} \mi{Var}_{\mc L}$,
$e : \mi{Var}_{\mc L}\longrightarrow {\mc U}_{\mf M}=\mi{GTerm}_{{\mc L}\cup \tilde{\mbb{W}}^*}$,
$e|_{\mi{freevars}(a)} : \mi{freevars}(a)\longrightarrow \mi{GTerm}_{{\mc L}\cup \tilde{\mbb{W}}^*}$,
$e|_{\mi{freevars}(a)}\in \mi{Subst}_{{\mc L}\cup \tilde{\mbb{W}}^*}$,
$\mi{dom}(e|_{\mi{freevars}(a)})=\mi{freevars}(a)=\mi{vars}(a)$;
$e|_{\mi{freevars}(a)}$ is applicable to $a$;
for all $1\leq i\leq n$, 
$\mi{vars}(t_i)\subseteq_{\mc F} \mi{Var}_{\mc L}$,
$e|_{\mi{vars}(t_i)} : \mi{vars}(t_i)\longrightarrow \mi{GTerm}_{{\mc L}\cup \tilde{\mbb{W}}^*}$,
$e|_{\mi{vars}(t_i)}\in \mi{Subst}_{{\mc L}\cup \tilde{\mbb{W}}^*}$,
$\mi{dom}(e|_{\mi{freevars}(a)})=\mi{vars}(a)\supseteq \mi{dom}(e|_{\mi{vars}(t_i)})=\mi{vars}(t_i)$,
$e|_{\mi{vars}(t_i)}\subseteq e|_{\mi{freevars}(a)}$;
$e|_{\mi{vars}(t_i)}$ and $e|_{\mi{freevars}(a)}$ are applicable to $t_i$;
$\|a\|_e^{\mf M}=\|p(t_1,\dots,t_n)\|_e^{\mf M}=p^{\mf M}(\|t_1\|_e^{\mf M},\dots,\|t_n\|_e^{\mf M})\overset{\text{(a)}}{=\!\!=} 
 p^{\mf M}(\|t_1(e|_{\mi{vars}(t_1)})\|_e^{\mf M},\dots,\|t_n(e|_{\mi{vars}(t_n)})\|_e^{\mf M})=
 \|a(e|_{\mi{freevars}(a)})\|_e^{\mf M}=\|p(t_1,\dots,t_n)e|_{\mi{freevars}(a)}\|_e^{\mf M}=\|p(t_1(e|_{\mi{freevars}(a)}),\dots,t_n(e|_{\mi{freevars}(a)}))\|_e^{\mf M}=
 \|p(t_1(e|_{\mi{vars}(t_1)}),\dots,t_n(e|_{\mi{vars}(t_n)}))\|_e^{\mf M}$.

Case 2:
$a\in \{\gz,\gu\}\cup \overline{C}_{\mc L}$ and $e\in {\mc S}_{\mf M}$.
Then $\mi{freevars}(a)=\emptyset$,
$e|_{\mi{freevars}(a)}=e|_\emptyset=\emptyset\in \mi{Subst}_{{\mc L}\cup \tilde{\mbb{W}}^*}$;
$e|_{\mi{freevars}(a)}$ is trivially applicable to $a$;
$\|a\|_e^{\mf M}=\|a(e|_{\mi{freevars}(a)})\|_e^{\mf M}$.

Case 3:
$a=Q x\, b\in \mi{QAtom}_{{\mc L}\cup \tilde{\mbb{W}}^*}$, $Q\in \{\forall,\exists\}$.
We get two cases for $Q$.

Case 3.1:
$Q=\forall$ and $e\in {\mc S}_{\mf M}$.
Then $a=Q x\, b=\forall x\, b\in \mi{QAtom}_{{\mc L}\cup \tilde{\mbb{W}}^*}$,
$b\in \mi{Atom}_{{\mc L}\cup \tilde{\mbb{W}}^*}$, 
$x\in \mi{vars}(b)=\mi{freevars}(a)\cup \{x\}\subseteq_{\mc F} \mi{Var}_{\mc L}$, 
$x\not\in \mi{freevars}(a)=\mi{vars}(b)-\{x\}$,
$\mi{boundvars}(a)=\mi{boundvars}(\forall x\, b)=\{x\}$, 
$e : \mi{Var}_{\mc L}\longrightarrow {\mc U}_{\mf M}=\mi{GTerm}_{{\mc L}\cup \tilde{\mbb{W}}^*}$,
$e|_{\mi{freevars}(a)} : \mi{freevars}(a)\longrightarrow \mi{GTerm}_{{\mc L}\cup \tilde{\mbb{W}}^*}$,
$e|_{\mi{freevars}(a)}\in \mi{Subst}_{{\mc L}\cup \tilde{\mbb{W}}^*}$,
$\mi{dom}(e|_{\mi{freevars}(a)})=\mi{freevars}(a)$;
for all $y\in \mi{freevars}(a)$, $e|_{\mi{freevars}(a)}(y)\in \mi{GTerm}_{{\mc L}\cup \tilde{\mbb{W}}^*}$ and $\mi{vars}(e|_{\mi{freevars}(a)}(y))=\emptyset$; 
$x\not\in \mi{range}(e|_{\mi{freevars}(a)})=\bigcup_{y\in \mi{freevars}(a)} \mi{vars}(e|_{\mi{freevars}(a)}(y))=\emptyset$;
$e|_{\mi{freevars}(a)}$ is applicable to $a=\forall x\, b$;
$e|_{\mi{freevars}(a)}\cup x/x : \mi{freevars}(a)\cup \{x\}\longrightarrow \mi{GTerm}_{{\mc L}\cup \tilde{\mbb{W}}^*}$,
$e|_{\mi{freevars}(a)}\cup x/x\in \mi{Subst}_{{\mc L}\cup \tilde{\mbb{W}}^*}$,
$\mi{dom}(e|_{\mi{freevars}(a)}\cup x/x)=\mi{vars}(b)=\mi{freevars}(a)\cup \{x\}$,
$\mi{range}(e|_{\mi{freevars}(a)}\cup x/x)=\mi{range}(e|_{\mi{freevars}(a)})\cup \mi{range}(x/x)=\{x\}$;
$e|_{\mi{freevars}(a)}\cup x/x$ is applicable to $b$;
for all $u\in {\mc U}_{\mf M}$, 
$e[x/u]\in {\mc S}_{\mf M}$,
$\mi{freevars}(b)=\mi{vars}(b)$;
from Case 1 for $b$ and $e[x/u]$, 
$\|b\|_{e[x/u]}^{\mf M}=\|b(e[x/u]|_{\mi{freevars}(b)})\|_{e[x/u]}^{\mf M}=\|b(e[x/u]|_{\mi{vars}(b)})\|_{e[x/u]}^{\mf M}=\|b(e[x/u]|_{\mi{freevars}(a)\cup \{x\}})\|_{e[x/u]}^{\mf M}$;
$\mi{range}(e|_{\mi{freevars}(a)})=\emptyset\subseteq \mi{dom}(x/u)=\mi{range}(e|_{\mi{freevars}(a)}\cup x/x)=\mi{range}(e|_{\mi{freevars}(a)})\cup \mi{range}(x/x)=\mi{range}(x/x)=\{x\}$,
$e[x/u]|_{\mi{freevars}(a)\cup \{x\}}=e[x/u]|_{\mi{freevars}(a)}\cup e[x/u]|_{\{x\}}=e|_{\mi{freevars}(a)}\cup x/u=(e|_{\mi{freevars}(a)}\cup x/x)\circ x/u=e|_{\mi{freevars}(a)}\circ x/u\cup x/x\circ x/u$,
$\mi{dom}(e[x/u]|_{\mi{freevars}(a)\cup \{x\}})=\mi{dom}((e|_{\mi{freevars}(a)}\cup x/x)\circ x/u)=\mi{dom}(e|_{\mi{freevars}(a)}\cup x/x)=\mi{vars}(b)=\mi{freevars}(a)\cup \{x\}$,
$\|b\|_{e[x/u]}^{\mf M}=\|b(e[x/u]|_{\mi{freevars}(a)\cup \{x\}})\|_{e[x/u]}^{\mf M}=\|b((e|_{\mi{freevars}(a)}\cup x/x)\circ x/u)\|_{e[x/u]}^{\mf M}=
 \|(b(e|_{\mi{freevars}(a)}\cup x/x))x/u\|_{e[x/u]}^{\mf M}$;
$b(e|_{\mi{freevars}(a)}\cup x/x)\in \mi{Atom}_{{\mc L}\cup \tilde{\mbb{W}}^*}$,
$\mi{freevars}(b(e|_{\mi{freevars}(a)}\cup x/x))=\mi{vars}(b(e|_{\mi{freevars}(a)}\cup x/x))=\mi{range}((e|_{\mi{freevars}(a)}\cup x/x)|_{\mi{vars}(b)})=\mi{range}(e|_{\mi{freevars}(a)}\cup x/x)=\{x\}$;
from Case 1 for $b(e|_{\mi{freevars}(a)}\cup x/x)$ and $e[x/u]$,
$\|b(e|_{\mi{freevars}(a)}\cup x/x)\|_{e[x/u]}^{\mf M}=\linebreak[4] \|(b(e|_{\mi{freevars}(a)}\cup x/x))e[x/u]|_{\mi{freevars}(b(e|_{\mi{freevars}(a)}\cup x/x))}\|_{e[x/u]}^{\mf M}=
 \|(b(e|_{\mi{freevars}(a)}\cup x/x))e[x/u]|_{\{x\}}\|_{e[x/u]}^{\mf M}=\linebreak[4]\|(b(e|_{\mi{freevars}(a)}\cup x/x))x/u\|_{e[x/u]}^{\mf M}$;
$\|b\|_{e[x/u]}^{\mf M}=\|b(e|_{\mi{freevars}(a)}\cup x/x)\|_{e[x/u]}^{\mf M}=\|(b(e|_{\mi{freevars}(a)}\cup x/x))x/u\|_{e[x/u]}^{\mf M}$,
$\|a\|_e^{\mf M}=\|\forall x\, b\|_e^{\mf M}=\bigfwedge_{u\in {\mc U}_{\mf M}} \|b\|_{e[x/u]}^{\mf M}=
 \|a(e|_{\mi{freevars}(a)})\|_e^{\mf M}=\|(\forall x\, b)e|_{\mi{freevars}(a)}\|_e^{\mf M}=\|\forall x\, b(e|_{\mi{freevars}(a)}\cup x/x)\|_e^{\mf M}=
 \bigfwedge_{u\in {\mc U}_{\mf M}} \|b(e|_{\mi{freevars}(a)}\cup x/x)\|_{e[x/u]}^{\mf M}$.

Case 3.2:
$Q=\exists$ and $e\in {\mc S}_{\mf M}$.
Then $a=Q x\, b=\exists x\, b\in \mi{QAtom}_{{\mc L}\cup \tilde{\mbb{W}}^*}$,
$b\in \mi{Atom}_{{\mc L}\cup \tilde{\mbb{W}}^*}$, 
$x\in \mi{vars}(b)=\mi{freevars}(a)\cup \{x\}\subseteq_{\mc F} \mi{Var}_{\mc L}$, 
$x\not\in \mi{freevars}(a)=\mi{vars}(b)-\{x\}$,
$\mi{boundvars}(a)=\mi{boundvars}(\exists x\, b)=\{x\}$, 
$e : \mi{Var}_{\mc L}\longrightarrow {\mc U}_{\mf M}=\mi{GTerm}_{{\mc L}\cup \tilde{\mbb{W}}^*}$,
$e|_{\mi{freevars}(a)} : \mi{freevars}(a)\longrightarrow \mi{GTerm}_{{\mc L}\cup \tilde{\mbb{W}}^*}$,
$e|_{\mi{freevars}(a)}\in \mi{Subst}_{{\mc L}\cup \tilde{\mbb{W}}^*}$,
$\mi{dom}(e|_{\mi{freevars}(a)})=\mi{freevars}(a)$;
for all $y\in \mi{freevars}(a)$, $e|_{\mi{freevars}(a)}(y)\in \mi{GTerm}_{{\mc L}\cup \tilde{\mbb{W}}^*}$ and $\mi{vars}(e|_{\mi{freevars}(a)}(y))=\emptyset$; 
$x\not\in \mi{range}(e|_{\mi{freevars}(a)})=\bigcup_{y\in \mi{freevars}(a)} \mi{vars}(e|_{\mi{freevars}(a)}(y))=\emptyset$;
$e|_{\mi{freevars}(a)}$ is applicable to $a=\exists x\, b$;
$e|_{\mi{freevars}(a)}\cup x/x : \mi{freevars}(a)\cup \{x\}\longrightarrow \mi{GTerm}_{{\mc L}\cup \tilde{\mbb{W}}^*}$,
$e|_{\mi{freevars}(a)}\cup x/x\in \mi{Subst}_{{\mc L}\cup \tilde{\mbb{W}}^*}$,
$\mi{dom}(e|_{\mi{freevars}(a)}\cup x/x)=\mi{vars}(b)=\mi{freevars}(a)\cup \{x\}$,
$\mi{range}(e|_{\mi{freevars}(a)}\cup x/x)=\mi{range}(e|_{\mi{freevars}(a)})\cup \mi{range}(x/x)=\{x\}$;
$e|_{\mi{freevars}(a)}\cup x/x$ is applicable to $b$;
for all $u\in {\mc U}_{\mf M}$, 
$e[x/u]\in {\mc S}_{\mf M}$,
$\mi{freevars}(b)=\mi{vars}(b)$;
from Case 1 for $b$ and $e[x/u]$, 
$\|b\|_{e[x/u]}^{\mf M}=\|b(e[x/u]|_{\mi{freevars}(b)})\|_{e[x/u]}^{\mf M}=\|b(e[x/u]|_{\mi{vars}(b)})\|_{e[x/u]}^{\mf M}=\|b(e[x/u]|_{\mi{freevars}(a)\cup \{x\}})\|_{e[x/u]}^{\mf M}$;
$\mi{range}(e|_{\mi{freevars}(a)})=\emptyset\subseteq \mi{dom}(x/u)=\mi{range}(e|_{\mi{freevars}(a)}\cup x/x)=\mi{range}(e|_{\mi{freevars}(a)})\cup \mi{range}(x/x)=\mi{range}(x/x)=\{x\}$,
$e[x/u]|_{\mi{freevars}(a)\cup \{x\}}=e[x/u]|_{\mi{freevars}(a)}\cup e[x/u]|_{\{x\}}=e|_{\mi{freevars}(a)}\cup x/u=(e|_{\mi{freevars}(a)}\cup x/x)\circ x/u=e|_{\mi{freevars}(a)}\circ x/u\cup x/x\circ x/u$,
$\mi{dom}(e[x/u]|_{\mi{freevars}(a)\cup \{x\}})=\mi{dom}((e|_{\mi{freevars}(a)}\cup x/x)\circ x/u)=\mi{dom}(e|_{\mi{freevars}(a)}\cup x/x)=\mi{vars}(b)=\mi{freevars}(a)\cup \{x\}$,
$\|b\|_{e[x/u]}^{\mf M}=\|b(e[x/u]|_{\mi{freevars}(a)\cup \{x\}})\|_{e[x/u]}^{\mf M}=\|b((e|_{\mi{freevars}(a)}\cup x/x)\circ x/u)\|_{e[x/u]}^{\mf M}=
 \|(b(e|_{\mi{freevars}(a)}\cup x/x))x/u\|_{e[x/u]}^{\mf M}$;
$b(e|_{\mi{freevars}(a)}\cup x/x)\in \mi{Atom}_{{\mc L}\cup \tilde{\mbb{W}}^*}$,
$\mi{freevars}(b(e|_{\mi{freevars}(a)}\cup x/x))=\mi{vars}(b(e|_{\mi{freevars}(a)}\cup x/x))=\mi{range}((e|_{\mi{freevars}(a)}\cup x/x)|_{\mi{vars}(b)})=\mi{range}(e|_{\mi{freevars}(a)}\cup x/x)=\{x\}$;
from Case 1 for $b(e|_{\mi{freevars}(a)}\cup x/x)$ and $e[x/u]$,
$\|b(e|_{\mi{freevars}(a)}\cup x/x)\|_{e[x/u]}^{\mf M}=\linebreak[4] \|(b(e|_{\mi{freevars}(a)}\cup x/x))e[x/u]|_{\mi{freevars}(b(e|_{\mi{freevars}(a)}\cup x/x))}\|_{e[x/u]}^{\mf M}=
 \|(b(e|_{\mi{freevars}(a)}\cup x/x))e[x/u]|_{\{x\}}\|_{e[x/u]}^{\mf M}=\linebreak[4]\|(b(e|_{\mi{freevars}(a)}\cup x/x))x/u\|_{e[x/u]}^{\mf M}$;
$\|b\|_{e[x/u]}^{\mf M}=\|b(e|_{\mi{freevars}(a)}\cup x/x)\|_{e[x/u]}^{\mf M}=\|(b(e|_{\mi{freevars}(a)}\cup x/x))x/u\|_{e[x/u]}^{\mf M}$,
$\|a\|_e^{\mf M}=\|\exists x\, b\|_e^{\mf M}=\bigfvee_{u\in {\mc U}_{\mf M}} \|b\|_{e[x/u]}^{\mf M}=
 \|a(e|_{\mi{freevars}(a)})\|_e^{\mf M}=\|(\exists x\, b)e|_{\mi{freevars}(a)}\|_e^{\mf M}=\|\exists x\, b(e|_{\mi{freevars}(a)}\cup x/x)\|_e^{\mf M}=
 \bigfvee_{u\in {\mc U}_{\mf M}} \|b(e|_{\mi{freevars}(a)}\cup x/x)\|_{e[x/u]}^{\mf M}$.

So, in all Cases 1--3, $\|a\|_e^{\mf M}=\|a(e|_{\mi{freevars}(a)})\|_e^{\mf M}$;
for all $a\in \mi{Atom}_{{\mc L}\cup \tilde{\mbb{W}}^*}\cup \{\gz,\gu\}\cup \overline{C}_{\mc L}\cup \mi{QAtom}_{{\mc L}\cup \tilde{\mbb{W}}^*}$ and $e\in {\mc S}_{\mf M}$,
$\|a\|_e^{\mf M}=\|a(e|_{\mi{freevars}(a)})\|_e^{\mf M}$;
(b) holds.

Let $p=a^r\in \mi{Pow}_{{\mc L}\cup \tilde{\mbb{W}}^*}$, $a\in \mi{Atom}_{{\mc L}\cup \tilde{\mbb{W}}^*}\cup \overline{C}_{\mc L}\cup \mi{QAtom}_{{\mc L}\cup \tilde{\mbb{W}}^*}$, $r\in \mbb{Q}^+$, and 
$e\in {\mc S}_{\mf M}$.
Then $\mi{freevars}(p)=\mi{freevars}(a^r)=\mi{freevars}(a)\subseteq_{\mc F} \mi{Var}_{\mc L}$,
$e : \mi{Var}_{\mc L}\longrightarrow {\mc U}_{\mf M}=\mi{GTerm}_{{\mc L}\cup \tilde{\mbb{W}}^*}$,
$e|_{\mi{freevars}(p)} : \mi{freevars}(p)\longrightarrow \mi{GTerm}_{{\mc L}\cup \tilde{\mbb{W}}^*}$,
$e|_{\mi{freevars}(p)}\in \mi{Subst}_{{\mc L}\cup \tilde{\mbb{W}}^*}$,
$\mi{dom}(e|_{\mi{freevars}(p)})=\mi{freevars}(p)=\mi{freevars}(a)$;
from the point (b), $e|_{\mi{freevars}(p)}=e|_{\mi{freevars}(a)}$ is applicable to $a$ and $p=a^r$;
$\|p\|_e^{\mf M}=\|a^r\|_e^{\mf M}=\left(\|a\|_e^{\mf M}\right)^r\overset{\text{(b)}}{=\!\!=} \left(\|a(e|_{\mi{freevars}(a)})\|_e^{\mf M}\right)^r=
 \|p(e|_{\mi{freevars}(p)})\|_e^{\mf M}=\|(a^r)e|_{\mi{freevars}(a)}\|_e^{\mf M}=\|(a(e|_{\mi{freevars}(a)}))^r\|_e^{\mf M}$;
for all $p\in \mi{Pow}_{{\mc L}\cup \tilde{\mbb{W}}^*}$ and $e\in {\mc S}_{\mf M}$, $\|p\|_e^{\mf M}=\|p(e|_{\mi{freevars}(p)})\|_e^{\mf M}$;
(c) holds.

Let $\Cn=p_0\swedge\cdots\swedge p_n\in \mi{Conj}_{{\mc L}\cup \tilde{\mbb{W}}^*}$, $p_i\in \mi{Pow}_{{\mc L}\cup \tilde{\mbb{W}}^*}$, and $e\in {\mc S}_{\mf M}$.
Then $\mi{freevars}(\Cn)\subseteq_{\mc F} \mi{Var}_{\mc L}$,
$e : \mi{Var}_{\mc L}\longrightarrow {\mc U}_{\mf M}=\mi{GTerm}_{{\mc L}\cup \tilde{\mbb{W}}^*}$,
$e|_{\mi{freevars}(\Cn)} : \mi{freevars}(\Cn)\longrightarrow \mi{GTerm}_{{\mc L}\cup \tilde{\mbb{W}}^*}$,
$e|_{\mi{freevars}(\Cn)}\in \mi{Subst}_{{\mc L}\cup \tilde{\mbb{W}}^*}$,
$\mi{dom}(e|_{\mi{freevars}(\Cn)})=\mi{freevars}(\Cn)$;
for all $i\leq n$, 
$\mi{freevars}(p_i)\subseteq_{\mc F} \mi{Var}_{\mc L}$,
$e|_{\mi{freevars}(p_i)} : \mi{freevars}(p_i)\longrightarrow \mi{GTerm}_{{\mc L}\cup \tilde{\mbb{W}}^*}$,
$e|_{\mi{freevars}(p_i)}\in \mi{Subst}_{{\mc L}\cup \tilde{\mbb{W}}^*}$,
$\mi{dom}(e|_{\mi{freevars}(\Cn)})=\mi{freevars}(\Cn)\supseteq \mi{dom}(e|_{\mi{freevars}(p_i)})=\mi{freevars}(p_i)$,
$e|_{\mi{freevars}(p_i)}\subseteq e|_{\mi{freevars}(\Cn)}$;
from the point (c) for $p_i$, $e|_{\mi{freevars}(p_i)}$ and $e|_{\mi{freevars}(\Cn)}$ are applicable to $p_i$;
$e|_{\mi{freevars}(\Cn)}$ is applicable to $\Cn$;
$\|\Cn\|_e^{\mf M}=\|p_0\swedge\cdots\swedge p_n\|_e^{\mf M}=\|p_0\|_e^{\mf M}\fswedge\cdots\fswedge \|p_n\|_e^{\mf M}\overset{\text{(c)}}{=\!\!=} 
 \|p_0(e|_{\mi{freevars}(p_0)})\|_e^{\mf M}\fswedge\cdots\fswedge\linebreak[4] \|p_n(e|_{\mi{freevars}(p_n)})\|_e^{\mf M}=
 \|\Cn(e|_{\mi{freevars}(\Cn)})\|_e^{\mf M}=\|(p_0\swedge\cdots\swedge p_n)e|_{\mi{freevars}(\Cn)}\|_e^{\mf M}=\|p_0(e|_{\mi{freevars}(\Cn)})\mult\cdots\mult p_n(e|_{\mi{freevars}(\Cn)})\|_e^{\mf M}=
 \|p_0(e|_{\mi{freevars}(p_0)})\mult\cdots\mult p_n(e|_{\mi{freevars}(p_n)})\|_e^{\mf M}$;
for all $\Cn\in \mi{Conj}_{{\mc L}\cup \tilde{\mbb{W}}^*}$ and $e\in {\mc S}_{\mf M}$, $\|\Cn\|_e^{\mf M}=\|\Cn(e|_{\mi{freevars}(\Cn)})\|_e^{\mf M}$;
(d) holds.

Let $l=\varepsilon_1\diamond \varepsilon_2\in \mi{OrdLit}_{{\mc L}\cup \tilde{\mbb{W}}^*}$, $\varepsilon_i\in \{\gz,\gu\}\cup \mi{Conj}_{{\mc L}\cup \tilde{\mbb{W}}^*}$, $\diamond\in \{\geql,\gleq,\gle\}$, and 
$e\in {\mc S}_{\mf M}$. 
Then $\mi{freevars}(l)\subseteq_{\mc F} \mi{Var}_{\mc L}$,
$e : \mi{Var}_{\mc L}\longrightarrow {\mc U}_{\mf M}=\mi{GTerm}_{{\mc L}\cup \tilde{\mbb{W}}^*}$,
$e|_{\mi{freevars}(l)} : \mi{freevars}(l)\longrightarrow \mi{GTerm}_{{\mc L}\cup \tilde{\mbb{W}}^*}$,
$e|_{\mi{freevars}(l)}\in \mi{Subst}_{{\mc L}\cup \tilde{\mbb{W}}^*}$,
$\mi{dom}(e|_{\mi{freevars}(l)})=\mi{freevars}(l)$;
for both $i$,
$\mi{freevars}(\varepsilon_i)\subseteq_{\mc F} \mi{Var}_{\mc L}$,
$e|_{\mi{freevars}(\varepsilon_i)} : \mi{freevars}(\varepsilon_i)\longrightarrow \mi{GTerm}_{{\mc L}\cup \tilde{\mbb{W}}^*}$,
$e|_{\mi{freevars}(\varepsilon_i)}\in \mi{Subst}_{{\mc L}\cup \tilde{\mbb{W}}^*}$,
$\mi{dom}(e|_{\mi{freevars}(l)})=\mi{freevars}(l)\supseteq \mi{dom}(e|_{\mi{freevars}(\varepsilon_i)})=\mi{freevars}(\varepsilon_i)$,
$e|_{\mi{freevars}(\varepsilon_i)}\subseteq e|_{\mi{freevars}(l)}$;
from the point (b) and (d) for $\varepsilon_i$, $e|_{\mi{freevars}(\varepsilon_i)}$ and $e|_{\mi{freevars}(l)}$ are applicable to $\varepsilon_i$;
$e|_{\mi{freevars}(l)}$ is applicable to $l$;
$\|l\|_e^{\mf M}=\|\varepsilon_1\diamond \varepsilon_2\|_e^{\mf M}=\|\varepsilon_1\|_e^{\mf M}\fdiamond \|\varepsilon_2\|_e^{\mf M}\overset{\text{(b,c)}}{=\!\!=}
 \|\varepsilon_1 e|_{\mi{freevars}(\varepsilon_1)}\|_e^{\mf M}\fdiamond \|\varepsilon_2 e|_{\mi{freevars}(\varepsilon_2)}\|_e^{\mf M}=
 \|l(e|_{\mi{freevars}(l)})\|_e^{\mf M}=\|(\varepsilon_1\diamond \varepsilon_2)e|_{\mi{freevars}(l)}\|_e^{\mf M}=\|(\varepsilon_1 e|_{\mi{freevars}(l)})\diamond (\varepsilon_2 e|_{\mi{freevars}(l)})\|_e^{\mf M}=
 \|(\varepsilon_1 e|_{\mi{freevars}(\varepsilon_1)})\diamond (\varepsilon_2 e|_{\mi{freevars}(\varepsilon_2)})\|_e^{\mf M}$;
for all $l\in \mi{OrdLit}_{{\mc L}\cup \tilde{\mbb{W}}^*}$ and $e\in {\mc S}_{\mf M}$, $\|l\|_e^{\mf M}=\|l(e|_{\mi{freevars}(l)})\|_e^{\mf M}$;
(e) holds.

Thus, (\ref{eq8r}) holds.
\qed
\end{proof}

\subsection{Full proof of the statement (\ref{eq8s}) of Theorem \ref{T3}} 
\label{S7.27}

\begin{proof}
Let $a\in {\mc A}=\mi{atoms}(\mbb{S})\cup \mi{tcons}(\mbb{S})\cup \mi{qatoms}(\mbb{S})\subseteq \mi{GAtom}_{{\mc L}\cup \tilde{\mbb{W}}^*}\cup \{\gz,\gu\}\cup \overline{C}_{\mc L}\cup \mi{GQAtom}_{{\mc L}\cup \tilde{\mbb{W}}^*}$ and
$e\in {\mc S}_{\mf M}$.
We get three cases for $a$.

Case 1:
$a=p(t_1,\dots,t_n)\in \mi{atoms}(\mbb{S})\subseteq \mi{GAtom}_{{\mc L}\cup \tilde{\mbb{W}}^*}$, $p\in \mi{preds}(\mbb{S})\subseteq \mi{Pred}_{\mc L}$, $t_i\in {\mc U}_{\mf M}=\mi{GTerm}_{{\mc L}\cup \tilde{\mbb{W}}^*}$, and 
$e\in {\mc S}_{\mf M}$.
Then, for all $1\leq i\leq n$, $\mi{vars}(t_i)=\emptyset$ and $e|_{\mi{vars}(t_i)}=e|_\emptyset=\emptyset$;
$a=p(t_1,\dots,t_n)\in \mi{dom}({\mc V})={\mc A}$,
$\|a\|_e^{\mf M}=\|p(t_1,\dots,t_n)\|_e^{\mf M}=p^{\mf M}(\|t_1\|_e^{\mf M},\dots,\|t_n\|_e^{\mf M})\overset{\text{(\ref{eq8r}a)}}{=\!\!=} 
 p^{\mf M}(t_1(e|_{\mi{vars}(t_1)}),\dots,t_n(e|_{\mi{vars}(t_n)}))=p^{\mf M}(t_1,\dots,t_n)={\mc V}(a)={\mc V}(p(t_1,\dots,t_n))$.

Case 2:
$a\in \mi{tcons}(\mbb{S})\subseteq \{\gz,\gu\}\cup \overline{C}_{\mc L}$.
We get three cases for $a$.

Case 2.1:
$a=\gz$ and $e\in {\mc S}_{\mf M}$.
Then $a=\gz\in \mi{dom}({\mc V}_0)\overset{\text{(\ref{eq8f}a)}}{=\!\!=} \mi{tcons}(\mbb{S})\cup \delta[0]=\mi{tcons}(\mbb{S})\subseteq \mi{dom}({\mc V})={\mc A}$ and
$\|a\|_e^{\mf M}=\|\gz\|_e^{\mf M}={\mc V}(a)={\mc V}(\gz)\overset{\text{(\ref{eq8ff}b)}}{=\!\!=} {\mc V}_0(\gz)=0$.

Case 2.2:
$a=\gu$ and $e\in {\mc S}_{\mf M}$.
Then $a=\gu\in \mi{dom}({\mc V}_0)\overset{\text{(\ref{eq8f}a)}}{=\!\!=} \mi{tcons}(\mbb{S})\cup \delta[0]=\mi{tcons}(\mbb{S})\subseteq \mi{dom}({\mc V})={\mc A}$ and
$\|a\|_e^{\mf M}=\|\gu\|_e^{\mf M}={\mc V}(a)={\mc V}(\gu)\overset{\text{(\ref{eq8ff}b)}}{=\!\!=} {\mc V}_0(\gu)=1$.

Case 2.3:
$a\in \overline{C}_{\mc L}$ and $e\in {\mc S}_{\mf M}$.
Then $a\in \mi{dom}({\mc V}_0)\overset{\text{(\ref{eq8f}a)}}{=\!\!=} \mi{tcons}(\mbb{S})\cup \delta[0]=\mi{tcons}(\mbb{S})\subseteq \mi{dom}({\mc V})={\mc A}$ and
$\|a\|_e^{\mf M}={\mc V}(a)\overset{\text{(\ref{eq8ff}b)}}{=\!\!=} {\mc V}_0(a)=\underline{a}$.

Case 3:
$a=Q x\, b\in \mi{qatoms}(\mbb{S})$, $Q\in \{\forall,\exists\}$.
We get two cases for $Q$.

Case 3.1:
$Q=\forall$ and $e\in {\mc S}_{\mf M}$.
Then $a=Q x\, b=\forall x\, b\in \mi{qatoms}(\mbb{S})\subseteq \mi{GQAtom}_{{\mc L}\cup \tilde{\mbb{W}}^*}$,
$b\in \mi{Atom}_{{\mc L}\cup \tilde{\mbb{W}}^*}$, 
$\mi{freevars}(\forall x\, b)=\emptyset$,
$\mi{freevars}(b)=\mi{vars}(b)=\mi{freevars}(\forall x\, b)\cup \{x\}=\{x\}$;
for all $u\in {\mc U}_{\mf M}$, 
$e[x/u]\in {\mc S}_{\mf M}$;
by (\ref{eq8n}) for $\forall x\, b$ and $u$, $b(x/u)\in \mi{atoms}(\mbb{S})\subseteq \mi{dom}({\mc V})={\mc A}$;
by (\ref{eq8r}b) for $b$ and $e[x/u]$, $\|b\|_{e[x/u]}^{\mf M}=\|b(e[x/u]|_{\mi{freevars}(b)})\|_{e[x/u]}^{\mf M}=\|b(e[x/u]|_{\{x\}})\|_{e[x/u]}^{\mf M}=\|b(x/u)\|_{e[x/u]}^{\mf M}$;
from Case 1 for $b(x/u)$ and $e[x/u]$, $\|b(x/u)\|_{e[x/u]}^{\mf M}={\mc V}(b(x/u))$;
$a=\forall x\, b\in \mi{dom}({\mc V})={\mc A}$;
by (\ref{eq8q}) for $\forall x\, b$,
$\|a\|_e^{\mf M}=\|\forall x\, b\|_e^{\mf M}=\bigfwedge_{u\in {\mc U}_{\mf M}} \|b\|_{e[x/u]}^{\mf M}={\mc V}(a)={\mc V}(\forall x\, b)=\bigfwedge_{u\in {\mc U}_{\mf M}} {\mc V}(b(x/u))$.

Case 3.2:
$Q=\exists$ and $e\in {\mc S}_{\mf M}$.
Then $a=Q x\, b=\exists x\, b\in \mi{qatoms}(\mbb{S})\subseteq \mi{GQAtom}_{{\mc L}\cup \tilde{\mbb{W}}^*}$,
$b\in \mi{Atom}_{{\mc L}\cup \tilde{\mbb{W}}^*}$, 
$\mi{freevars}(\exists x\, b)=\emptyset$,
$\mi{freevars}(b)=\mi{vars}(b)=\mi{freevars}(\exists x\, b)\cup \{x\}=\{x\}$;
for all $u\in {\mc U}_{\mf M}$,
$e[x/u]\in {\mc S}_{\mf M}$;
by (\ref{eq8n}) for $\exists x\, b$ and $u$, $b(x/u)\in \mi{atoms}(\mbb{S})\subseteq \mi{dom}({\mc V})={\mc A}$;
by (\ref{eq8r}b) for $b$ and $e[x/u]$, $\|b\|_{e[x/u]}^{\mf M}=\|b(e[x/u]|_{\mi{freevars}(b)})\|_{e[x/u]}^{\mf M}=\|b(e[x/u]|_{\{x\}})\|_{e[x/u]}^{\mf M}=\|b(x/u)\|_{e[x/u]}^{\mf M}$;
from Case 1 for $b(x/u)$ and $e[x/u]$, $\|b(x/u)\|_{e[x/u]}^{\mf M}={\mc V}(b(x/u))$;
$a=\exists x\, b\in \mi{dom}({\mc V})={\mc A}$;
by (\ref{eq8qq}) for $\exists x\, b$,
$\|a\|_e^{\mf M}=\|\exists x\, b\|_e^{\mf M}=\bigfvee_{u\in {\mc U}_{\mf M}} \|b\|_{e[x/u]}^{\mf M}={\mc V}(a)={\mc V}(\exists x\, b)=\bigfvee_{u\in {\mc U}_{\mf M}} {\mc V}(b(x/u))$.

So, in all Cases 1--3, $\|a\|_e^{\mf M}={\mc V}(a)$;
for all $a\in {\mc A}$ and $e\in {\mc S}_{\mf M}$, $\|a\|_e^{\mf M}={\mc V}(a)$;
(a) holds.

Let $\varepsilon\in \{\gz,\gu\}\cup \mi{GConj}_{\mc A}^{{\mc L}\cup \tilde{\mbb{W}}^*}$ and $e\in {\mc S}_{\mf M}$.
We get two cases for $\varepsilon$.

Case 4:
$\varepsilon\in \{\gz,\gu\}\subseteq \mi{tcons}(\mbb{S})\subseteq \mi{dom}({\mc V})={\mc A}$ and $e\in {\mc S}_{\mf M}$.
Then, by (a) for $\varepsilon$, $\|\varepsilon\|_e^{\mf M}=\|\varepsilon\|^{\mc V}={\mc V}(\varepsilon)$.

Case 5:
$\varepsilon\in \mi{GConj}_{\mc A}^{{\mc L}\cup \tilde{\mbb{W}}^*}$ and $e\in {\mc S}_{\mf M}$.
Then $\mi{atoms}(\varepsilon)\cup \mi{qatoms}(\varepsilon)\subseteq \mi{dom}({\mc V})={\mc A}$,
$\varepsilon=a_0^{q_0}\swedge\cdots\swedge a_n^{q_n}$, 
$a_i\in \mi{atoms}(\varepsilon)\cup \mi{tcons}(\varepsilon)\cup \mi{qatoms}(\varepsilon)\subseteq \mi{dom}({\mc V})={\mc A}$;
for all $i<i'\leq n$, $a_i\neq a_{i'}$; 
$q_i\in \mbb{Q}^+$,
$\|\varepsilon\|_e^{\mf M}=\|a_0^{q_0}\swedge\cdots\swedge a_n^{q_n}\|_e^{\mf M}=\left(\|a_0\|_e^{\mf M}\right)^{q_0}\fswedge\cdots\fswedge \left(\|a_n\|_e^{\mf M}\right)^{q_n}\overset{\text{(a)}}{=\!\!=} 
 \|\varepsilon\|^{\mc V}=\|a_0^{q_0}\swedge\cdots\swedge a_n^{q_n}\|^{\mc V}={\mc V}(a_0)^{q_0}\fswedge\cdots\fswedge {\mc V}(a_n)^{q_n}$.

So, in both Cases 4 and 5, $\|\varepsilon\|_e^{\mf M}=\|\varepsilon\|^{\mc V}$;
for all $\varepsilon\in \{\gz,\gu\}\cup \mi{GConj}_{\mc A}^{{\mc L}\cup \tilde{\mbb{W}}^*}$ and $e\in {\mc S}_{\mf M}$, $\|\varepsilon\|_e^{\mf M}=\|\varepsilon\|^{\mc V}$;
(b) holds.

Thus, (\ref{eq8s}) holds.
\qed
\end{proof}

\subsection{Full proof of the statement (\ref{eq8t}) of Theorem \ref{T3}} 
\label{S7.28}

\begin{proof}
Let $l=\varepsilon_1\diamond \varepsilon_2\in \mbb{S}\subseteq \mi{GOrdCl}_{\mc A}^{{\mc L}\cup \tilde{\mbb{W}}^*}$,
$\varepsilon_i\in \{\gz,\gu\}\cup \mi{GConj}_{\mc A}^{{\mc L}\cup \tilde{\mbb{W}}^*}$, $\diamond\in \{\geql,\gleq,\gle\}$, being unit, and $e\in {\mc S}_{\mf M}$.
We get three cases for $\diamond\in \{\geql,\gleq,\gle\}$.

Case 1:
$\diamond=\geql$.
Then $l=\varepsilon_1\diamond \varepsilon_2=\varepsilon_1\geql \varepsilon_2\in \mbb{S}$.
We get four cases for $\varepsilon_1, \varepsilon_2\in \{\gz,\gu\}\cup \mi{GConj}_{\mc A}^{{\mc L}\cup \tilde{\mbb{W}}^*}$.

Case 1.1:
For both $i$, either $\varepsilon_i=\gz$ or there exists $a_i^*\in \mi{atoms}(\varepsilon_i)\cup \mi{qatoms}(\varepsilon_i)$ such that $a_i^*\geql \gz\in \mbb{S}$; 
$e\in {\mc S}_{\mf M}$.
Then, for both $i$,
either $\varepsilon_i=\gz$, $\|\varepsilon_i\|_e^{\mf M}=\|\gz\|_e^{\mf M}=0$;
or there exists $a_i^*\in \mi{atoms}(\varepsilon_i)\cup \mi{qatoms}(\varepsilon_i)$ satisfying $a_i^*\geql \gz\in \mbb{S}$;
$\varepsilon_i\in \mi{GConj}_{\mc A}^{{\mc L}\cup \tilde{\mbb{W}}^*}$,
$a_i^*\in \mi{atoms}(\varepsilon_i)\cup \mi{qatoms}(\varepsilon_i)\subseteq \mi{dom}({\mc V})={\mc A}$,
$a_i^*\geql \gz\in \langle \mbb{S}\rangle$,
${\mc V}(a_i^*)\overset{\text{(\ref{eq8ff}g)}}{=\!\!=} 0$,
$\|\varepsilon_i\|_e^{\mf M}\overset{\text{(\ref{eq8s}b)}}{=\!\!=} \|\varepsilon_i\|^{\mc V}=0$;
$\|\varepsilon_i\|_e^{\mf M}=0$;
$\|l\|_e^{\mf M}=\|\varepsilon_1\geql \varepsilon_2\|_e^{\mf M}=\|\varepsilon_1\|_e^{\mf M}\feql \|\varepsilon_2\|_e^{\mf M}=0\feql 0=1$,
${\mf M}\models_e l$.

Case 1.2:
Either $\varepsilon_1=\gz$ or there exists $a_1^*\in \mi{atoms}(\varepsilon_1)\cup \mi{qatoms}(\varepsilon_1)$ such that $a_1^*\geql \gz\in \mbb{S}$;
$\varepsilon_2\neq \gz$, and for all $a_2\in \mi{atoms}(\varepsilon_2)\cup \mi{qatoms}(\varepsilon_2)$, $a_2\geql \gz\not\in \mbb{S}$.
Then $\varepsilon_1\neq \gu$,
$\varepsilon_1\in \{\gz\}\cup \mi{GConj}_{\mc A}^{{\mc L}\cup \tilde{\mbb{W}}^*}$,
$\varepsilon_2\in \{\gu\}\cup \mi{GConj}_{\mc A}^{{\mc L}\cup \tilde{\mbb{W}}^*}$;
either $\varepsilon_2=\gu$;
for all $a_2\in \mi{atoms}(\varepsilon_2)\cup \mi{qatoms}(\varepsilon_2)=\emptyset$, $\gz\gle a_2\in \mbb{S}$;
or $\varepsilon_2\in \mi{GConj}_{\mc A}^{{\mc L}\cup \tilde{\mbb{W}}^*}$, 
$\mi{atoms}(\varepsilon_2)\cup \mi{tcons}(\varepsilon_2)\cup \mi{qatoms}(\varepsilon_2)\subseteq {\mc A}=\mi{atoms}(\mbb{S})\cup \mi{tcons}(\mbb{S})\cup \mi{qatoms}(\mbb{S})$;
for all $a_2\in \mi{atoms}(\varepsilon_2)\cup \mi{qatoms}(\varepsilon_2)\subseteq \mi{atoms}(\mbb{S})\cup \mi{qatoms}(\mbb{S})$, $\gz\gle a_2\underset{\text{(\ref{eq8az})}}{\in} \mbb{S}$;
for all $a_2\in \mi{atoms}(\varepsilon_2)\cup \mi{qatoms}(\varepsilon_2)$, $\gz\gle a_2\in \mbb{S}$;
$\varepsilon_1\geql \varepsilon_2\in \mbb{S}$;
there exists a contradiction of $\mbb{S}$, which is a contradiction that there does not exist a contradiction of $\mbb{S}$.

Case 1.3:
$\varepsilon_1\neq \gz$, and for all $a_1\in \mi{atoms}(\varepsilon_1)\cup \mi{qatoms}(\varepsilon_1)$, $a_1\geql \gz\not\in \mbb{S}$;
either $\varepsilon_2=\gz$ or there exists $a_2^*\in \mi{atoms}(\varepsilon_2)\cup \mi{qatoms}(\varepsilon_2)$ such that $a_2^*\geql \gz\in \mbb{S}$.
Then $\varepsilon_1\in \{\gu\}\cup \mi{GConj}_{\mc A}^{{\mc L}\cup \tilde{\mbb{W}}^*}$,
either $\varepsilon_1=\gu$;
for all $a_1\in \mi{atoms}(\varepsilon_1)\cup \mi{qatoms}(\varepsilon_1)=\emptyset$, $\gz\gle a_1\in \mbb{S}$;
or $\varepsilon_1\in \mi{GConj}_{\mc A}^{{\mc L}\cup \tilde{\mbb{W}}^*}$, 
$\mi{atoms}(\varepsilon_1)\cup \mi{tcons}(\varepsilon_1)\cup \mi{qatoms}(\varepsilon_1)\subseteq {\mc A}=\mi{atoms}(\mbb{S})\cup \mi{tcons}(\mbb{S})\cup \mi{qatoms}(\mbb{S})$;
for all $a_1\in \mi{atoms}(\varepsilon_1)\cup \mi{qatoms}(\varepsilon_1)\subseteq \mi{atoms}(\mbb{S})\cup \mi{qatoms}(\mbb{S})$, $\gz\gle a_1\underset{\text{(\ref{eq8az})}}{\in} \mbb{S}$;
for all $a_1\in \mi{atoms}(\varepsilon_1)\cup \mi{qatoms}(\varepsilon_1)$, $\gz\gle a_1\in \mbb{S}$;
$\varepsilon_2\neq \gu$,
$\varepsilon_2\in \{\gz\}\cup \mi{GConj}_{\mc A}^{{\mc L}\cup \tilde{\mbb{W}}^*}$,
$\varepsilon_1\geql \varepsilon_2\in \mbb{S}$;
there exists a contradiction of $\mbb{S}$, which is a contradiction that there does not exist a contradiction of $\mbb{S}$.

Case 1.4:
For both $i$, $\varepsilon_i\neq \gz$, and for all $a_i\in \mi{atoms}(\varepsilon_i)\cup \mi{qatoms}(\varepsilon_i)$, $a_i\geql \gz\not\in \mbb{S}$;
$e\in {\mc S}_{\mf M}$.
Then, for both $i$, $\varepsilon_i\in \{\gu\}\cup \mi{GConj}_{{\mc A}^\gu}^{{\mc L}\cup \tilde{\mbb{W}}^*}=\{\gu\}\cup \mi{GConj}_{\mc A}^{{\mc L}\cup \tilde{\mbb{W}}^*}$;
either $\varepsilon_1=\varepsilon_2$ or $\varepsilon_1\neq \varepsilon_2$;
either $\varepsilon_1=\varepsilon_2$,
$\|l\|_e^{\mf M}=\|\varepsilon_1\geql \varepsilon_2\|_e^{\mf M}=\|\varepsilon_1\geql \varepsilon_1\|_e^{\mf M}=\|\varepsilon_1\|_e^{\mf M}\feql \|\varepsilon_1\|_e^{\mf M}=1$,
${\mf M}\models_e l$;
or $\varepsilon_1\neq \varepsilon_2$,
${\mc A}^\gu=\mi{atoms}(\mbb{S})\cup \{\gu\}\cup (\mi{tcons}(\mbb{S})\cap \overline{C}_{\mc L})\cup \mi{qatoms}(\mbb{S})\subseteq
             \mi{GAtom}_{{\mc L}\cup \tilde{\mbb{W}}^*}\cup \{\gu\}\cup \overline{C}_{\mc L}\cup \mi{GQAtom}_{{\mc L}\cup \tilde{\mbb{W}}^*}$,
$\varepsilon_1\geql \varepsilon_2\in \mi{GOrdLit}_{{\mc A}^\gu}^{{\mc L}\cup \tilde{\mbb{W}}^*}\subseteq
                                     \mi{GOrdLit}_{\mi{GAtom}_{{\mc L}\cup \tilde{\mbb{W}}^*}\cup \{\gu\}\cup \overline{C}_{\mc L}\cup \mi{GQAtom}_{{\mc L}\cup \tilde{\mbb{W}}^*}}^{{\mc L}\cup \tilde{\mbb{W}}^*}$;
$\varepsilon_1\geql \varepsilon_2$ is not a contradiction or a tautology;
$\mi{atoms}(\varepsilon_1)\cup \mi{tcons}(\varepsilon_1)\cup \mi{qatoms}(\varepsilon_1),
 \mi{atoms}(\varepsilon_2)\cup \mi{tcons}(\varepsilon_2)\cup \mi{qatoms}(\varepsilon_2)\subseteq {\mc A}^\gu=\mi{atoms}(\mbb{S})\cup \{\gu\}\cup (\mi{tcons}(\mbb{S})\cap \overline{C}_{\mc L})\cup \mi{qatoms}(\mbb{S})$;
for all $a\in \mi{atoms}(\varepsilon_1)\cup \mi{qatoms}(\varepsilon_1)\cup \mi{atoms}(\varepsilon_2)\cup \mi{qatoms}(\varepsilon_2)\subseteq \mi{atoms}(\mbb{S})\cup \mi{qatoms}(\mbb{S})$, 
$\gz\gle a\underset{\text{(\ref{eq8az})}}{\in} \mbb{S}$;
$\{\varepsilon_1\geql \varepsilon_2\}\subseteq \mbb{S}$ is guarded with respect to $\mbb{S}$;
$\varepsilon_1\geql \varepsilon_2\in \langle \mbb{S}\rangle$,
$\mi{reduced}(\varepsilon_1\geql \varepsilon_2)=\mi{reduced}^-(\varepsilon_1\geql \varepsilon_2)\geql \mi{reduced}^+(\varepsilon_1\geql \varepsilon_2)\in \mi{clo}\subseteq \mi{GLit}_{{\mc A}^\gu}^{{\mc L}\cup \tilde{\mbb{W}}^*}$,
$\mi{reduced}^-(\varepsilon_1\geql \varepsilon_2), \mi{reduced}^+(\varepsilon_1\geql \varepsilon_2)\in \{\gu\}\cup \mi{GConj}_{{\mc A}^\gu}^{{\mc L}\cup \tilde{\mbb{W}}^*}=\{\gu\}\cup \mi{GConj}_{\mc A}^{{\mc L}\cup \tilde{\mbb{W}}^*}$,
$\|\mi{reduced}^-(\varepsilon_1\geql \varepsilon_2)\|_e^{\mf M}\overset{\text{(\ref{eq8s}b)}}{=\!\!=} \|\mi{reduced}^-(\varepsilon_1\geql \varepsilon_2)\|^{\mc V}\overset{\text{(\ref{eq8ff}d)}}{=\!\!=} 
 \|\mi{reduced}^+(\varepsilon_1\geql \varepsilon_2)\|_e^{\mf M}\overset{\text{(\ref{eq8s}b)}}{=\!\!=} \|\mi{reduced}^+(\varepsilon_1\geql \varepsilon_2)\|^{\mc V}$,
$\|\varepsilon_1\|_e^{\mf M}\overset{\text{(\ref{eq7ii})}}{=\!\!=} \|\varepsilon_2\|_e^{\mf M}$,
$\|l\|_e^{\mf M}=\|\varepsilon_1\geql \varepsilon_2\|_e^{\mf M}=\|\varepsilon_1\|_e^{\mf M}\feql \|\varepsilon_2\|_e^{\mf M}=1$,
${\mf M}\models_e l$;
${\mf M}\models_e l$.

Case 2:
$\diamond=\gleq$.
Then $l=\varepsilon_1\diamond \varepsilon_2=\varepsilon_1\gleq \varepsilon_2\in \mbb{S}$.
We get three cases for $\varepsilon_1, \varepsilon_2\in \{\gz,\gu\}\cup \mi{GConj}_{\mc A}^{{\mc L}\cup \tilde{\mbb{W}}^*}$.

Case 2.1:
Either $\varepsilon_1=\gz$ or there exists $a_1^*\in \mi{atoms}(\varepsilon_1)\cup \mi{qatoms}(\varepsilon_1)$ such that $a_1^*\geql \gz\in \mbb{S}$; 
$e\in {\mc S}_{\mf M}$.
Then either $\varepsilon_1=\gz$, $\|\varepsilon_1\|_e^{\mf M}=\|\gz\|_e^{\mf M}=0$;
or there exists $a_1^*\in \mi{atoms}(\varepsilon_1)\cup \mi{qatoms}(\varepsilon_1)$ satisfying $a_1^*\geql \gz\in \mbb{S}$;
$\varepsilon_1\in \mi{GConj}_{\mc A}^{{\mc L}\cup \tilde{\mbb{W}}^*}$,
$a_1^*\in \mi{atoms}(\varepsilon_1)\cup \mi{qatoms}(\varepsilon_1)\subseteq \mi{dom}({\mc V})={\mc A}$,
$a_1^*\geql \gz\in \langle \mbb{S}\rangle$,
${\mc V}(a_1^*)\overset{\text{(\ref{eq8ff}g)}}{=\!\!=} 0$,
$\|\varepsilon_1\|_e^{\mf M}\overset{\text{(\ref{eq8s}b)}}{=\!\!=} \|\varepsilon_1\|^{\mc V}=0$;
$\|\varepsilon_1\|_e^{\mf M}=0$;
$\|l\|_e^{\mf M}=\|\varepsilon_1\gleq \varepsilon_2\|_e^{\mf M}=\|\varepsilon_1\|_e^{\mf M}\fleq \|\varepsilon_2\|_e^{\mf M}=0\fleq \|\varepsilon_2\|_e^{\mf M}=1$,
${\mf M}\models_e l$.

Case 2.2:
$\varepsilon_1\neq \gz$, and for all $a_1\in \mi{atoms}(\varepsilon_1)\cup \mi{qatoms}(\varepsilon_1)$, $a_1\geql \gz\not\in \mbb{S}$;
either $\varepsilon_2=\gz$ or there exists $a_2^*\in \mi{atoms}(\varepsilon_2)\cup \mi{qatoms}(\varepsilon_2)$ such that $a_2^*\geql \gz\in \mbb{S}$.
Then $\varepsilon_1\in \{\gu\}\cup \mi{GConj}_{\mc A}^{{\mc L}\cup \tilde{\mbb{W}}^*}$,
either $\varepsilon_1=\gu$;
for all $a_1\in \mi{atoms}(\varepsilon_1)\cup \mi{qatoms}(\varepsilon_1)=\emptyset$, $\gz\gle a_1\in \mbb{S}$;
or $\varepsilon_1\in \mi{GConj}_{\mc A}^{{\mc L}\cup \tilde{\mbb{W}}^*}$, 
$\mi{atoms}(\varepsilon_1)\cup \mi{tcons}(\varepsilon_1)\cup \mi{qatoms}(\varepsilon_1)\subseteq {\mc A}=\mi{atoms}(\mbb{S})\cup \mi{tcons}(\mbb{S})\cup \mi{qatoms}(\mbb{S})$;
for all $a_1\in \mi{atoms}(\varepsilon_1)\cup \mi{qatoms}(\varepsilon_1)\subseteq \mi{atoms}(\mbb{S})\cup \mi{qatoms}(\mbb{S})$, $\gz\gle a_1\underset{\text{(\ref{eq8az})}}{\in} \mbb{S}$;
for all $a_1\in \mi{atoms}(\varepsilon_1)\cup \mi{qatoms}(\varepsilon_1)$, $\gz\gle a_1\in \mbb{S}$;
$\varepsilon_2\neq \gu$,
$\varepsilon_2\in \{\gz\}\cup \mi{GConj}_{\mc A}^{{\mc L}\cup \tilde{\mbb{W}}^*}$,
$\varepsilon_1\gleq \varepsilon_2\in \mbb{S}$;
there exists a contradiction of $\mbb{S}$, which is a contradiction that there does not exist a contradiction of $\mbb{S}$.

Case 2.3:
For both $i$, $\varepsilon_i\neq \gz$, and for all $a_i\in \mi{atoms}(\varepsilon_i)\cup \mi{qatoms}(\varepsilon_i)$, $a_i\geql \gz\not\in \mbb{S}$;
$e\in {\mc S}_{\mf M}$.
Then, for both $i$, $\varepsilon_i\in \{\gu\}\cup \mi{GConj}_{{\mc A}^\gu}^{{\mc L}\cup \tilde{\mbb{W}}^*}=\{\gu\}\cup \mi{GConj}_{\mc A}^{{\mc L}\cup \tilde{\mbb{W}}^*}$;
either $\varepsilon_2\sqsubseteq \varepsilon_1$ or $\varepsilon_2\not\sqsubseteq \varepsilon_1$;
either $\varepsilon_2\sqsubseteq \varepsilon_1$,
$\|\varepsilon_1\|_e^{\mf M}\underset{\text{(\ref{eq7aaa})}}{\leq} \|\varepsilon_2\|_e^{\mf M}$,
$\|l\|_e^{\mf M}=\|\varepsilon_1\gleq \varepsilon_2\|_e^{\mf M}=\|\varepsilon_1\|_e^{\mf M}\fleq \|\varepsilon_2\|_e^{\mf M}=1$,
${\mf M}\models_e l$;
or $\varepsilon_2\not\sqsubseteq \varepsilon_1$,
${\mc A}^\gu=\mi{atoms}(\mbb{S})\cup \{\gu\}\cup (\mi{tcons}(\mbb{S})\cap \overline{C}_{\mc L})\cup \mi{qatoms}(\mbb{S})\subseteq
             \mi{GAtom}_{{\mc L}\cup \tilde{\mbb{W}}^*}\cup \{\gu\}\cup \overline{C}_{\mc L}\cup \mi{GQAtom}_{{\mc L}\cup \tilde{\mbb{W}}^*}$,
$\varepsilon_1\gleq \varepsilon_2\in \mi{GOrdLit}_{{\mc A}^\gu}^{{\mc L}\cup \tilde{\mbb{W}}^*}\subseteq
                                     \mi{GOrdLit}_{\mi{GAtom}_{{\mc L}\cup \tilde{\mbb{W}}^*}\cup \{\gu\}\cup \overline{C}_{\mc L}\cup \mi{GQAtom}_{{\mc L}\cup \tilde{\mbb{W}}^*}}^{{\mc L}\cup \tilde{\mbb{W}}^*}$;
$\varepsilon_1\gleq \varepsilon_2$ is not a contradiction or a tautology;
$\mi{atoms}(\varepsilon_1)\cup \mi{tcons}(\varepsilon_1)\cup \mi{qatoms}(\varepsilon_1),
 \mi{atoms}(\varepsilon_2)\cup \mi{tcons}(\varepsilon_2)\cup \mi{qatoms}(\varepsilon_2)\subseteq {\mc A}^\gu=\mi{atoms}(\mbb{S})\cup \{\gu\}\cup (\mi{tcons}(\mbb{S})\cap \overline{C}_{\mc L})\cup \mi{qatoms}(\mbb{S})$;
for all $a\in \mi{atoms}(\varepsilon_1)\cup \mi{qatoms}(\varepsilon_1)\cup \mi{atoms}(\varepsilon_2)\cup \mi{qatoms}(\varepsilon_2)\subseteq \mi{atoms}(\mbb{S})\cup \mi{qatoms}(\mbb{S})$, 
$\gz\gle a\underset{\text{(\ref{eq8az})}}{\in} \mbb{S}$;
$\{\varepsilon_1\gleq \varepsilon_2\}\subseteq \mbb{S}$ is guarded with respect to $\mbb{S}$;
$\varepsilon_1\gleq \varepsilon_2\in \langle \mbb{S}\rangle$,
$\mi{reduced}(\varepsilon_1\gleq \varepsilon_2)=\mi{reduced}^-(\varepsilon_1\gleq \varepsilon_2)\gleq \mi{reduced}^+(\varepsilon_1\gleq \varepsilon_2)\in \mi{clo}\subseteq \mi{GLit}_{{\mc A}^\gu}^{{\mc L}\cup \tilde{\mbb{W}}^*}$,
$\mi{reduced}^-(\varepsilon_1\gleq \varepsilon_2), \mi{reduced}^+(\varepsilon_1\gleq \varepsilon_2)\in \{\gu\}\cup \mi{GConj}_{{\mc A}^\gu}^{{\mc L}\cup \tilde{\mbb{W}}^*}=\{\gu\}\cup \mi{GConj}_{\mc A}^{{\mc L}\cup \tilde{\mbb{W}}^*}$,
$\|\mi{reduced}^-(\varepsilon_1\gleq \varepsilon_2)\|_e^{\mf M}\overset{\text{(\ref{eq8s}b)}}{=\!\!=} \|\mi{reduced}^-(\varepsilon_1\gleq \varepsilon_2)\|^{\mc V}\underset{\text{(\ref{eq8ff}e)}}{\leq}
 \|\mi{reduced}^+(\varepsilon_1\gleq \varepsilon_2)\|_e^{\mf M}\overset{\text{(\ref{eq8s}b)}}{=\!\!=} \|\mi{reduced}^+(\varepsilon_1\gleq \varepsilon_2)\|^{\mc V}$,
$\|\varepsilon_1\|_e^{\mf M}\underset{\text{(\ref{eq7iii})}}{\leq} \|\varepsilon_2\|_e^{\mf M}$,
$\|l\|_e^{\mf M}=\|\varepsilon_1\gleq \varepsilon_2\|_e^{\mf M}=\|\varepsilon_1\|_e^{\mf M}\fleq \|\varepsilon_2\|_e^{\mf M}=1$,
${\mf M}\models_e l$;
${\mf M}\models_e l$.

Case 3:
$\diamond=\gle$.
Then $l=\varepsilon_1\diamond \varepsilon_2=\varepsilon_1\gle \varepsilon_2\in \mbb{S}$.
We get three cases for $\varepsilon_1, \varepsilon_2\in \{\gz,\gu\}\cup \mi{GConj}_{\mc A}^{{\mc L}\cup \tilde{\mbb{W}}^*}$.

Case 3.1:
Either $\varepsilon_2=\gz$ or there exists $a_2^*\in \mi{atoms}(\varepsilon_2)\cup \mi{qatoms}(\varepsilon_2)$ such that $a_2^*\geql \gz\in \mbb{S}$.
Then either $\varepsilon_1=\gu$ or $\varepsilon_1\neq \gu$;
either $\varepsilon_1=\gu$, 
$\varepsilon_1\gle \varepsilon_2=\gu\gle \varepsilon_2\in \mbb{S}$;
$\gu\gle \varepsilon_2\in \mi{GOrdLit}_{\mc A}^{{\mc L}\cup \tilde{\mbb{W}}^*}$ is a contradiction;
there exists a contradiction of $\mbb{S}$, which is a contradiction that there does not exist a contradiction of $\mbb{S}$;
or $\varepsilon_1\neq \gu$,
$\varepsilon_1\in \{\gz\}\cup \mi{GConj}_{\mc A}^{{\mc L}\cup \tilde{\mbb{W}}^*}$;
either $\varepsilon_2=\gz$,
$\varepsilon_1\gle \varepsilon_2=\varepsilon_1\gle \gz\in \mbb{S}$;
$\varepsilon_1\gle \gz\in \mi{GOrdLit}_{\mc A}^{{\mc L}\cup \tilde{\mbb{W}}^*}$ is a contradiction;
there exists a contradiction of $\mbb{S}$, which is a contradiction that there does not exist a contradiction of $\mbb{S}$;
or $\varepsilon_2\in \mi{GConj}_{\mc A}^{{\mc L}\cup \tilde{\mbb{W}}^*}$;
there exists a contradiction of $\mbb{S}$, which is a contradiction that there does not exist a contradiction of $\mbb{S}$.

Case 3.2:
Either $\varepsilon_1=\gz$ or there exists $a_1^*\in \mi{atoms}(\varepsilon_1)\cup \mi{qatoms}(\varepsilon_1)$ such that $a_1^*\geql \gz\in \mbb{S}$; 
$\varepsilon_2\neq \gz$, and for all $a_1\in \mi{atoms}(\varepsilon_1)\cup \mi{qatoms}(\varepsilon_1)$, $a_1\geql \gz\not\in \mbb{S}$;
$e\in {\mc S}_{\mf M}$.
Then either $\varepsilon_1=\gz$, $\|\varepsilon_1\|_e^{\mf M}=\|\gz\|_e^{\mf M}=0$;
or there exists $a_1^*\in \mi{atoms}(\varepsilon_1)\cup \mi{qatoms}(\varepsilon_1)$ satisfying $a_1^*\geql \gz\in \mbb{S}$;
$\varepsilon_1\in \mi{GConj}_{\mc A}^{{\mc L}\cup \tilde{\mbb{W}}^*}$,
$a_1^*\in \mi{atoms}(\varepsilon_1)\cup \mi{qatoms}(\varepsilon_1)\subseteq \mi{dom}({\mc V})={\mc A}$,
$a_1^*\geql \gz\in \langle \mbb{S}\rangle$,
${\mc V}(a_1^*)\overset{\text{(\ref{eq8ff}g)}}{=\!\!=} 0$,
$\|\varepsilon_1\|_e^{\mf M}\overset{\text{(\ref{eq8s}b)}}{=\!\!=} \|\varepsilon_1\|^{\mc V}=0$;
$\|\varepsilon_1\|_e^{\mf M}=0$;
$\varepsilon_2\in \{\gu\}\cup \mi{GConj}_{{\mc A}^\gu}^{{\mc L}\cup \tilde{\mbb{W}}^*}=\{\gu\}\cup \mi{GConj}_{\mc A}^{{\mc L}\cup \tilde{\mbb{W}}^*}$,
$\mi{atoms}(\varepsilon_2)\cup \mi{tcons}(\varepsilon_2)\cup \mi{qatoms}(\varepsilon_2)\subseteq {\mc A}^\gu=\mi{atoms}(\mbb{S})\cup \{\gu\}\cup (\mi{tcons}(\mbb{S})\cap \overline{C}_{\mc L})\cup \mi{qatoms}(\mbb{S})$;
for all $c_2\in \mi{tcons}(\varepsilon_2)\subseteq \{\gu\}\cup (\mi{tcons}(\mbb{S})\cap \overline{C}_{\mc L})\subseteq {\mc A}^\gu\subseteq \mi{dom}({\mc V})={\mc A}$,
either $c_2=\gu$, ${\mc V}(c_2)={\mc V}(\gu)\overset{\text{(\ref{eq8ff}b)}}{=\!\!=} {\mc V}_0(\gu)=1$,
or $c_2\in \mi{tcons}(\mbb{S})\cap \overline{C}_{\mc L}$, ${\mc V}(c_2)\overset{\text{(\ref{eq8ff}b)}}{=\!\!=} {\mc V}_0(c_2)=\underline{c_2}\in C_{\mc L}\subseteq (0,1)$;
${\mc V}(c_2)\in (0,1]$;
for all $a_2\in \mi{atoms}(\varepsilon_2)\cup \mi{qatoms}(\varepsilon_2)\subseteq \delta[\xi]=\mi{atoms}(\mbb{S})\cup \mi{qatoms}(\mbb{S})\subseteq \mi{dom}({\mc V})={\mc A}$, 
$\gz\gle a_2\underset{\text{(\ref{eq8az})}}{\in} \mbb{S}$,
$\gz\gle a_2\in \langle \mbb{S}\rangle$,
${\mc V}(a_2)\underset{\text{(\ref{eq8ff}h)}}{\in} (0,1]$;
$\|\varepsilon_1\|_e^{\mf M}=0<\|\varepsilon_2\|_e^{\mf M}\overset{\text{(\ref{eq8s}b)}}{=\!\!=} \|\varepsilon_2\|^{\mc V}\in (0,1]$,
$\|l\|_e^{\mf M}=\|\varepsilon_1\gle \varepsilon_2\|_e^{\mf M}=\|\varepsilon_1\|_e^{\mf M}\fle \|\varepsilon_2\|_e^{\mf M}=1$,
${\mf M}\models_e l$.

Case 3.3:
For both $i$, $\varepsilon_i\neq \gz$, and for all $a_i\in \mi{atoms}(\varepsilon_i)\cup \mi{qatoms}(\varepsilon_i)$, $a_i\geql \gz\not\in \mbb{S}$;
$e\in {\mc S}_{\mf M}$.
Then, for both $i$, $\varepsilon_i\in \{\gu\}\cup \mi{GConj}_{{\mc A}^\gu}^{{\mc L}\cup \tilde{\mbb{W}}^*}=\{\gu\}\cup \mi{GConj}_{\mc A}^{{\mc L}\cup \tilde{\mbb{W}}^*}$;
either $\varepsilon_1\sqsubseteq \varepsilon_2$ or $\varepsilon_1\not\sqsubseteq \varepsilon_2$;
either $\varepsilon_1\sqsubseteq \varepsilon_2$,
$\varepsilon_1\gle \varepsilon_2\in \mbb{S}$;
there exists a contradiction of $\mbb{S}$, which is a contradiction that there does not exist a contradiction of $\mbb{S}$;
or $\varepsilon_1\not\sqsubseteq \varepsilon_2$,
${\mc A}^\gu=\mi{atoms}(\mbb{S})\cup \{\gu\}\cup (\mi{tcons}(\mbb{S})\cap \overline{C}_{\mc L})\cup \mi{qatoms}(\mbb{S})\subseteq
             \mi{GAtom}_{{\mc L}\cup \tilde{\mbb{W}}^*}\cup \{\gu\}\cup \overline{C}_{\mc L}\cup \mi{GQAtom}_{{\mc L}\cup \tilde{\mbb{W}}^*}$,
$\varepsilon_1\gle \varepsilon_2\in \mi{GOrdLit}_{{\mc A}^\gu}^{{\mc L}\cup \tilde{\mbb{W}}^*}\subseteq
                                    \mi{GOrdLit}_{\mi{GAtom}_{{\mc L}\cup \tilde{\mbb{W}}^*}\cup \{\gu\}\cup \overline{C}_{\mc L}\cup \mi{GQAtom}_{{\mc L}\cup \tilde{\mbb{W}}^*}}^{{\mc L}\cup \tilde{\mbb{W}}^*}$;
$\varepsilon_1\gle \varepsilon_2$ is not a contradiction or a tautology;
$\mi{atoms}(\varepsilon_1)\cup \mi{tcons}(\varepsilon_1)\cup \mi{qatoms}(\varepsilon_1),
 \mi{atoms}(\varepsilon_2)\cup \mi{tcons}(\varepsilon_2)\cup \mi{qatoms}(\varepsilon_2)\subseteq {\mc A}^\gu=\mi{atoms}(\mbb{S})\cup \{\gu\}\cup (\mi{tcons}(\mbb{S})\cap \overline{C}_{\mc L})\cup \mi{qatoms}(\mbb{S})$;
for all $c_2\in \mi{tcons}(\varepsilon_2)\subseteq \{\gu\}\cup (\mi{tcons}(\mbb{S})\cap \overline{C}_{\mc L})\subseteq {\mc A}^\gu\subseteq \mi{dom}({\mc V})={\mc A}$,
either $c_2=\gu$, ${\mc V}(c_2)={\mc V}(\gu)\overset{\text{(\ref{eq8ff}b)}}{=\!\!=} {\mc V}_0(\gu)=1$,
or $c_2\in \mi{tcons}(\mbb{S})\cap \overline{C}_{\mc L}$, ${\mc V}(c_2)\overset{\text{(\ref{eq8ff}b)}}{=\!\!=} {\mc V}_0(c_2)=\underline{c_2}\in C_{\mc L}\subseteq (0,1)$;
${\mc V}(c_2)\in (0,1]$;
for all $a\in \mi{atoms}(\varepsilon_1)\cup \mi{qatoms}(\varepsilon_1)\cup \mi{atoms}(\varepsilon_2)\cup \mi{qatoms}(\varepsilon_2)\subseteq 
              \delta[\xi]=\mi{atoms}(\mbb{S})\cup \mi{qatoms}(\mbb{S})\subseteq \mi{dom}({\mc V})={\mc A}$, 
$\gz\gle a\underset{\text{(\ref{eq8az})}}{\in} \mbb{S}$,
$\gz\gle a\in \langle \mbb{S}\rangle$,
${\mc V}(a)\underset{\text{(\ref{eq8ff}h)}}{\in} (0,1]$;
$\|\varepsilon_2\|_e^{\mf M}\overset{\text{(\ref{eq8s}b)}}{=\!\!=} \|\varepsilon_2\|^{\mc V}\in (0,1]$;
$\{\varepsilon_1\gle \varepsilon_2\}\subseteq \mbb{S}$ is guarded with respect to $\mbb{S}$;
$\varepsilon_1\gle \varepsilon_2\in \langle \mbb{S}\rangle$,
$\mi{reduced}(\varepsilon_1\gle \varepsilon_2)=\mi{reduced}^-(\varepsilon_1\gle \varepsilon_2)\gle \mi{reduced}^+(\varepsilon_1\gle \varepsilon_2)\in \mi{clo}\subseteq \mi{GLit}_{{\mc A}^\gu}^{{\mc L}\cup \tilde{\mbb{W}}^*}$,
$\mi{reduced}^-(\varepsilon_1\gle \varepsilon_2), \mi{reduced}^+(\varepsilon_1\gle \varepsilon_2)\in \{\gu\}\cup \mi{GConj}_{{\mc A}^\gu}^{{\mc L}\cup \tilde{\mbb{W}}^*}=\{\gu\}\cup \mi{GConj}_{\mc A}^{{\mc L}\cup \tilde{\mbb{W}}^*}$,
$\|\mi{reduced}^-(\varepsilon_1\gle \varepsilon_2)\|_e^{\mf M}\overset{\text{(\ref{eq8s}b)}}{=\!\!=} \|\mi{reduced}^-(\varepsilon_1\gle \varepsilon_2)\|^{\mc V}\underset{\text{(\ref{eq8ff}f)}}{<}
 \|\mi{reduced}^+(\varepsilon_1\gle \varepsilon_2)\|_e^{\mf M}\overset{\text{(\ref{eq8s}b)}}{=\!\!=} \|\mi{reduced}^+(\varepsilon_1\gle \varepsilon_2)\|^{\mc V}$,
$\|\varepsilon_1\|_e^{\mf M}\underset{\text{(\ref{eq7iiii})}}{<} \|\varepsilon_2\|_e^{\mf M}$,
$\|l\|_e^{\mf M}=\|\varepsilon_1\gle \varepsilon_2\|_e^{\mf M}=\|\varepsilon_1\|_e^{\mf M}\fle \|\varepsilon_2\|_e^{\mf M}=1$,
${\mf M}\models_e l$;
${\mf M}\models_e l$.

So, in all Cases 1--3, ${\mf M}\models_e l$;
for all $l\in \mbb{S}$ and $e\in {\mc S}_{\mf M}$, ${\mf M}\models_e l$.

Thus, (\ref{eq8t}) holds.
\qed
\end{proof}


\end{document}